\documentclass[11pt,a4paper]{article}
\usepackage[T1]{fontenc}
\usepackage{lmodern}
\usepackage{mathtools}
\usepackage{jheppub}
\usepackage{array}
\hypersetup{
  pdftitle={Spectral Convergence and Continuum Gap Persistence in Yang-Mills Theory},
  pdfauthor={Arshid Shabir, Bobby Eka Gunara and Mir Faizal}
}
\allowdisplaybreaks[2]
\DeclareRobustCommand{\suppref}[2]{\hyperlink{proof.#1}{#2}}
\newcounter{result}[section]
\renewcommand{\theresult}{\thesection.\arabic{result}}

\newcommand{\resultheading}[4]{%
  \par\smallskip{\raggedright\noindent\refstepcounter{result}\label{res:main:#1}%
  \textbf{#2~\theresult\ (#3).} {\small(\suppref{#1}{#4})}\par}%
  \nobreak\smallskip\noindent\ignorespaces
}

\title{Spectral Convergence and Continuum Gap Persistence in Yang-Mills Theory}
\author[a]{Arshid Shabir,}
\author[b]{Bobby Eka Gunara,}
\author[a,c,d]{and Mir Faizal}
\affiliation[a]{Canadian Quantum Research Center, 460 Doyle Ave 106, Kelowna, BC V1Y 0C2, Canada}
\affiliation[b]{Theoretical High Energy Physics Research Group, Institut Teknologi Bandung, Bandung, Indonesia}
\affiliation[c]{Irving K. Barber School of Arts and Sciences, University of British Columbia Okanagan, BC V1V 1V7, Canada}
\affiliation[d]{Computational Mathematics Group, Faculty of Sciences, Hasselt University, Agoralaan Gebouw D, Diepenbeek, 3590 Belgium}
\emailAdd{aslone186@gmail.com}
\emailAdd{bobby@itb.ac.id}
\emailAdd{mirfaizalmir@gmail.com}

\abstract{We give a conditional mass-gap theorem for the local gauge-invariant fields of four-dimensional pure Yang-Mills theory. On a tuned family of Wilson lattices, a lower bound at a fixed physical matching scale passes to the full fine-lattice Hamiltonian if every sector discarded by exact blocking satisfies an independent energy estimate. The resulting lower bound is a positive multiple of the scale fixed by the ultraviolet coupling, uniform in spatial volume and along the admissible cutoff sequence. We give two sufficient matching criteria, one based on the conductance of a reversible time-slice transition and the other on localization of the Hamiltonian. Both control the complementary states and their coupling to the retained states. Convergence of physical-time matrix elements gives the energy and vacuum recovery needed to preserve the bound. A vacuum-preserving unitary that intertwines time translations then carries it to the full space of local fields. Establishing the uniform Wilson estimates and constructing and identifying the renormalized local fields remain open.}

\makeatletter
\def\@fpheader{\strut}
\makeatother

\usepackage[pass]{geometry}
\newlength{\MainHOffset}
\newlength{\MainVOffset}
\usepackage{xcolor,amsthm,mathrsfs,aliascnt,needspace}
\let\MainExp\exp
\let\MainLog\log
\usepackage{physics}
\let\AppendixExp\exp
\let\AppendixLog\log
\let\exp\MainExp
\let\log\MainLog
\usepackage{bookmark}
\usepackage{cleveref}
\newtheorem{theorem}{Theorem}[section]
\newaliascnt{proposition}{theorem}
\newtheorem{proposition}[proposition]{Proposition}
\aliascntresetthe{proposition}
\newaliascnt{lemma}{theorem}
\newtheorem{lemma}[lemma]{Lemma}
\aliascntresetthe{lemma}
\newaliascnt{corollary}{theorem}
\newtheorem{corollary}[corollary]{Corollary}
\aliascntresetthe{corollary}

\newaliascnt{definition}{theorem}
\newtheorem{definition}[definition]{Definition}
\aliascntresetthe{definition}
\newaliascnt{remark}{theorem}
\newtheorem{remark}[remark]{Remark}
\aliascntresetthe{remark}

\newaliascnt{hypothesis}{theorem}
\newtheorem{hypothesis}[hypothesis]{Hypothesis}
\aliascntresetthe{hypothesis}
\newaliascnt{problem}{theorem}
\newtheorem{problem}[problem]{Problem}
\aliascntresetthe{problem}
\theoremstyle{definition}
\newaliascnt{example}{theorem}
\newtheorem{example}[example]{Example}
\aliascntresetthe{example}
\theoremstyle{remark}
\newaliascnt{discussion}{theorem}

\aliascntresetthe{discussion}
\crefname{hypothesis}{Hypothesis}{Hypotheses}
\Crefname{hypothesis}{Hypothesis}{Hypotheses}

\newcommand{\spec}{\operatorname{spec}}
\newcommand{\Ran}{\operatorname{Ran}}
\newcommand{\Dom}{\operatorname{Dom}}

\newcommand{\cH}{\mathcal H}
\newcommand{\cE}{\mathcal E}

\newcommand{\bbR}{\mathbb R}
\newcommand{\bbC}{\mathbb C}
\newcommand{\bbZ}{\mathbb Z}
\newcommand{\bbN}{\mathbb N}

\makeatletter
\DeclareRobustCommand{\ProofDestination}[1]{\ifmeasuring@\else\pdfdest name {#1} xyz\relax\fi}
\makeatother
\newcommand{\topic}[2]{\par\addvspace{2.2ex}\needspace{4\baselineskip}\noindent
  \hypertarget{#1}{}\bookmark[level=2,dest=#1]{#2}{\large\bfseries #2}\par\nobreak\smallskip}
\newcommand{\Dtopic}[2]{\topic{arch.#1}{#2}}
\newcommand{\stagdest}[1]{\ProofDestination{proof.#1}}
\newcommand{\sanchor}[1]{\hypertarget{proof.#1}{}\label{proof.folio:#1}}
\newcommand{\sref}[2]{\hyperlink{proof.#1}{#2}}
\newcommand{\sresult}[2]{\par\addvspace{.75\baselineskip}\needspace{3\baselineskip}\noindent\sanchor{#1}\textbf{#2}\par\nobreak\smallskip\noindent}
\newcommand{\Main}[2]{\hyperlink{#1}{#2}}

\begin{document}
\maketitle

\section{Introduction}

Suppose a fine-lattice Hamiltonian has three energies $0$, $M$ and $M/n$, with $M>0$ and $n>1$. Retain the states at $0$ and $M$. Time evolution on this subspace agrees exactly with fine-lattice evolution at every physical time. The retained gap is $M$ for every $n$, even as the lowest excitation of the fine theory tends to zero. Exact blocking in Wilson theory raises the same question: what controls the energy of the gauge-invariant states discarded by the block transformation?

In four-dimensional pure Yang-Mills theory the classical action contains no mass parameter \cite{r1}. Asymptotic freedom permits a scale to be fixed by the short-distance coupling \cite{r2,r3,r4}. The mass-gap problem for a compact simple gauge group $G$ asks whether a nontrivial relativistic quantum theory on $\mathbb R^{1,3}$ exists in which every excitation lies at least a fixed positive energy above the vacuum in units of that scale \cite{r5,r6}. A Wilson loop probes the response to external charges \cite{r7}. Bounding that response leaves open the energy of states outside the channels it probes.

Our result connects three Hamiltonians: the Hamiltonian at a physical matching scale on a tuned Wilson trajectory, the original fine-lattice Hamiltonian, and the generator of time translations of the continuum local fields. At fixed cutoff, estimates for discarded states carry a matching-scale bound back to the full fine-lattice space. In the continuum limit, convergence of energies and of the projections onto the vacuum carries the bound to the limiting theory. Both comparisons must use the same stationary states and the same normalization of physical time.

\subsection{A conditional continuum theorem}

Let $H_a$ be the nonnegative Hamiltonian of a stationary Wilson cutoff theory at spacing $a$, with the spatial volume left implicit. Let $\Omega_a$ be its normalized vacuum and $P_a=|\Omega_a\rangle\langle\Omega_a|$ its full zero-energy projection. The estimate we seek in physical Euclidean time is
\begin{equation*}
  \langle v,e^{-tH_a}v\rangle\le C_{a,v}e^{-m_*t},
  \qquad v\in D_a,\quad t\ge0 ,
  \tag{1.1}\label{eq:main:1:1}
\end{equation*}
where $D_a$ is a norm-dense gauge-invariant subspace of $(I-P_a)\mathcal H_a$. The exponent $m_*>0$ is common to all spatial volumes and all sufficiently small spacings in the selected family. The finite prefactor may depend on the theory and the vector.

The six hypotheses are stated in full in \hyperlink{proof.hypothesis.2.22}{Appendix B}. An S prefix identifies the indexed statements and equations in the appendices.
For the stationary torus application, the additional matching conditions in
Hypotheses~\ref{hyp:ch10-YM-package} and~\ref{hyp:ch12-OS-package}
refer to the very sequence used in the spectral comparison.

\resultheading{theorem.2.32}{Theorem}{Conditional reconstruction from uniform cutoff estimates}{S2.32}
\emph{Assume that a family of pure Wilson theories with group $G$ admits the exact blocking and tuned ultraviolet trajectory of Hypotheses~\suppref{hypothesis.2.22}{S2.22} and \suppref{hypothesis.2.23}{S2.23}, and that its stationary Hamiltonians obey \eqref{eq:main:1:1} as in Hypothesis~\suppref{hypothesis.2.24}{S2.24}. On the same family assume the Euclidean limits, local reconstruction and Yang-Mills identification of Hypotheses~\suppref{hypothesis.2.26}{S2.26} and \suppref{hypothesis.2.27}{S2.27}, and the comparison of physical Hamiltonian forms, including the rank-one vacuum projection, of Hypothesis~\suppref{hypothesis.2.28}{S2.28}. Then the reconstructed gauge-invariant fields define a nontrivial relativistic pure Yang-Mills theory on $\mathbb R^{1,3}$. Its Hamiltonian $H$ has a unique vacuum up to phase and}
\begin{equation*}
  \operatorname{spec}(H)\subset\{0\}\cup[m_*,\infty).
  \tag{1.2}\label{eq:main:1:2}
\end{equation*}
\emph{In particular, $m(H)=\inf(\operatorname{spec}(H)\setminus\{0\})\ge m_*>0$.}

\smallskip\noindent\emph{Proof.}
The first two hypotheses select a common tuned family. Osterwalder-Schrader (OS) reconstruction on tests flat on all coincidence diagonals \cite{r8,r9,r10} gives the physical local-field Hilbert space, its invariant vacuum and its nonnegative Hamiltonian (Proposition~\suppref{proposition.2.14}{S2.14}). The local identification hypothesis fixes the field content and normalization of the resulting theory. On each cutoff space, the spectral theorem applied to \eqref{eq:main:1:1} on the dense centered subspace excludes spectral weight in $(0,m_*)$ (Lemma~\suppref{lemma.2.25}{S2.25}). Thus the cutoff Hamiltonian form dominates $m_*\|(I-P_a)v\|^2$. Recover a vector in the limiting form domain by cutoff vectors whose energies, norms and vacuum components converge. Passing to the limit gives the same bound for the reconstructed Hamiltonian form (Theorem~\ref{res:main:theorem.2.30}). Its zero-energy projection has rank one by Hypothesis~\suppref{hypothesis.2.28}{S2.28}. A centered local insertion of positive norm gives a nonzero vacuum complement. The positive threshold is finite and may be the edge of continuous spectrum.\hfill$\square$

\subsection{The gap in physical units}
\label{sec:principal-implications}

For the tuned Wilson family, the lower bound takes the form $m_*=c_*\Lambda_{\rm RG}$. Here $\Lambda_{\rm RG}$ is the mass scale fixed by the ultraviolet normalization. The constant $c_*>0$ is the margin left by the terminal estimate after the comparisons back to the original lattice. Under the hypotheses of Theorem~\ref{res:main:theorem.10.35}, the same $c_*$ works for every spatial volume and every sufficiently small admissible spacing $a_{{\rm cut},N}=L^{-N}a_{\rm phys}$, where $L$ is the blocking factor and $a_{\rm phys}$ is the fixed normalization spacing. The product $c_*\Lambda_{\rm RG}$ bounds the bottom of the positive spectrum, including a possible continuous threshold.

At each such spacing the bound passes to the spatial thermodynamic limit under vacuum-compatible form recovery. One can also use the stationary correlation estimate of Proposition~\ref{res:main:proposition.11.25}, provided the centered insertion vectors are dense in the physical vacuum complement and their reflected translates represent the physical semigroup. The continuum comparison then gives \eqref{eq:main:1:2} on the full physical Hilbert space under the local-field hypotheses. Table~\ref{tab:principal-implications} collects the estimates used at each stage.

\begin{table}[htbp]
\centering
\small
\renewcommand{\arraystretch}{1.18}
\begin{tabular}{@{}>{\raggedright\arraybackslash}p{.21\linewidth}@{\hspace{.025\linewidth}}>{\raggedright\arraybackslash}p{.34\linewidth}@{\hspace{.025\linewidth}}>{\raggedright\arraybackslash}p{.395\linewidth}@{}}
\hline
Stage & Required estimate or identification & Spectral consequence\\
\hline
Matching scale to fine lattice \newline Thm.~\ref{res:main:theorem.10.35} &
A terminal estimate, lower bounds on the discarded states and a positive margin after all comparison losses. &
Every fine-lattice vacuum complement has a common lower bound in physical units.\\
Cutoff states to bounded continuum observables \newline Thms.~\ref{res:main:theorem.2.30}, \ref{res:main:theorem.12.39} &
Recovery of energies and vacuum components, given directly or obtained from physical-time matrix elements and dense-core decay. &
The limiting form inherits the lower bound. In the physical-time formulation the constant spans its kernel.\\
Bounded observables to local fields \newline Thm.~\ref{res:main:theorem.13.36} &
A vacuum-preserving unitary onto the full cyclic space of the renormalized fields, intertwining time evolution. &
The local-field Hamiltonian has a simple vacuum and the same interval free of positive spectrum.\\
\hline
\end{tabular}
\caption{Passage of a lower bound in physical energy from a terminal Wilson action to the Hamiltonian of local fields.}
\label{tab:principal-implications}
\end{table}

Theorems~\ref{res:main:theorem.2.30} and~\ref{res:main:theorem.12.39} give an abstract recovery criterion and a way to verify it from physical-time matrix elements. In the six-hypothesis theorem the full limiting zero-energy projection is assumed to have rank one. In the physical-time formulation one starts with an invariant unit vector. The recovered form bound then rules out any zero mode orthogonal to it. Qualitative clustering on a dense family can determine the vacuum multiplicity from the strong limit $e^{-tH_a}\to P_a$ as $t\to\infty$ (Corollary~\suppref{corollary.2.8}{S2.8}). Exponential decay with a common exponent is the additional condition that excludes positive spectral weight below $m_*$ (Proposition~\ref{res:main:proposition.2.6}).

Ba\l{}aban derived small-field effective actions, controlled renormalization expansions and estimated large-field contributions in four-dimensional lattice gauge theory \cite{r15,r16,r17}. Magnen, Rivasseau and S\'en\'eor constructed four-dimensional Yang-Mills theory with an infrared cutoff \cite{r18}. Earlier work of the authors pursued a reflection-positive construction starting at fixed-spacing strong coupling \cite{r31,r32,r33,r34,r35}. Here the open estimates extend along a tuned Wilson family through the physical matching scale, uniformly in spatial volume. Section~\ref{sec:outstanding-estimates} states what remains to establish the cutoff bound and identify its continuum Hamiltonian with that of local Yang-Mills fields.

\section{The Wilson transfer Hamiltonian}

A Wilson transfer step has duration $a$. The eigenvalue that determines the physical threshold can therefore approach one as $a$ tends to zero. We first fix the conversion between transfer and Hamiltonian units and identify the class of Euclidean correlations that tests the entire physical spectrum.

\subsection{Physical time from the transfer operator}

At fixed lattice spacing $a>0$, take an open Euclidean time interval $\{-M,\ldots,M\}$ and a periodic spatial lattice with $N\ge2$ sites in each direction. Write $\Lambda_{M,N}$ for the cylinder. An oriented link carries a group element, and reversing its orientation inverts the element. For each plaquette $p$, let $U_p$ be the ordered product around its boundary. If $\rho$ is a faithful finite-dimensional unitary representation of the gauge group, $d_\rho$ its dimension and $\chi_\rho$ its character, the Wilson action at $\beta>0$ is
\begin{equation*}
 S_{M,N,\beta}(U)=\beta\sum_{p\subset\Lambda_{M,N}}
 \left(1-\frac{1}{d_\rho}\operatorname{Re}\chi_\rho(U_p)\right).
 \tag{2.1}\label{eq:main:2:1}
\end{equation*}
Here each unoriented plaquette occurs once. The probability measure has density proportional to $e^{-S_{M,N,\beta}}$ with respect to product Haar measure. Conjugation of $U_p$ at its base point leaves the character invariant. The transfer construction applies to any compact connected gauge group in the stated faithful representation \cite{r11,r12,r36}.

Let $X_N$ be the product of the gauge group over positively oriented spatial links, with product Haar probability $\nu_N$. Residual gauge transformations act unitarily on $L^2(\nu_N)$, and their invariant subspace is the physical one. In temporal gauge the transfer $T_{N,\beta}$ is a kinetic convolution between two strictly positive spatial weights. Strict positivity of every convolution multiplier in the character expansion gives operator positivity and injectivity. The continuous, symmetric, strictly positive integral kernel makes the transfer compact and positivity improving. Its largest eigenvalue $r_{N,\beta}=\|T_{N,\beta}\|$ is simple, with strictly positive normalized eigenfunction $\Omega_{N,\beta}$. Uniqueness and gauge covariance imply that $\Omega_{N,\beta}$ is gauge invariant. Appendix C gives the character expansion and the vacuum construction in Theorems~\suppref{theorem.3.7}{S3.7}, \suppref{theorem.3.12}{S3.12} and \suppref{theorem.3.13}{S3.13}.

Normalize $\widehat T_{N,\beta}=T_{N,\beta}/r_{N,\beta}$, so that each step fixes the vacuum and represents physical time $a$. Definition~\suppref{definition.3.14}{S3.14} gives
\begin{equation*}
 H_{a,N,\beta}=-\frac{1}{a}\log\widehat T_{N,\beta}.
 \tag{2.2}\label{eq:main:2:2}
\end{equation*}
Injectivity excludes a spectral atom at zero, although zero can be an accumulation point of the transfer spectrum. On its logarithmic domain $H_{a,N,\beta}$ is nonnegative and self-adjoint. On the physical space $\widehat T_{N,\beta}=e^{-aH_{a,N,\beta}}$. A block transfer spanning $b$ fine steps therefore associates a contraction $e^{-bam}$ with physical energy $m$.

\subsection{The stationary state and its reversible form}
Sending the two temporal boundaries to infinity at fixed $a$ and fixed spatial volume selects vacuum matrix elements. Powers of the normalized transfer project onto its simple top eigenspace in this limit. The one-slice vacuum law is $\pi_{N,\beta}=\Omega_{N,\beta}^{2}\nu_N$. Conjugating the normalized transfer by multiplication by $\Omega_{N,\beta}$ gives a self-adjoint Markov contraction $P_{N,\beta}$ on $L^2(\pi_{N,\beta})$. Write $p_{N,\beta}(U,dV)$ for its transition law. The eigenvalue equation gives unit total mass of this law, and symmetry of the transfer kernel gives detailed balance. The constant function one represents the normalized vacuum. In this representation the physical vectors are precisely the spatial-gauge-invariant functions.

Past and future of the stationary process are conditionally independent given the time-zero slice. Reversibility identifies their reflected conditional laws, so that the OS pairing of future cylinders $F,G$ is the $L^2(\pi_{N,\beta})$ inner product of $\mathbb E[F\mid X_0]$ and $\mathbb E[G\mid X_0]$. This map kills exactly the null vectors and its range contains the bounded functions of $X_0$. On completion it is unitary and intertwines a forward time shift with $P_{N,\beta}$. Restriction to invariant vectors gives the physical finite-volume identification (Theorem~\suppref{theorem.3.19}{S3.19} and Eq.~(\suppref{equation.3.101}{S3.101})). The corresponding identifications in the spatial and continuum limits enter as hypotheses.

For a square-integrable function $f$, detailed balance gives the time-normalized transfer form
\begin{equation*}
 \mathcal E_{a,N,\beta}(f,f)=\frac{1}{2a}
 \int_{X_N}\int_{X_N}|f(U)-f(V)|^2\,
 \pi_{N,\beta}(dU)p_{N,\beta}(U,dV).
 \tag{2.3}\label{eq:main:2:3}
\end{equation*}
For a nontrivial gauge group, let $\lambda_{a,N,\beta}$ be the upper edge of the transfer spectrum on centered invariant functions. This space contains a nonzero centered plaquette observable. Positivity and injectivity imply $\lambda_{a,N,\beta}>0$, while compactness and the simple vacuum imply $\lambda_{a,N,\beta}<1$. Denote by $\mathfrak m_{a,N,\beta}$ the infimum of \eqref{eq:main:2:3} over unit vectors in this space and by $m_{a,N,\beta}$ the lower edge of its Hamiltonian spectrum. Theorem~\suppref{theorem.3.22}{S3.22} gives
\begin{equation*}
 \mathfrak m_{a,N,\beta}=\frac{1-\lambda_{a,N,\beta}}{a},
 \qquad
 m_{a,N,\beta}=-\frac{1}{a}\log\lambda_{a,N,\beta}.
 \tag{2.4}\label{eq:main:2:4}
\end{equation*}
The first identity follows from the variational principle, the second from \eqref{eq:main:2:2}. If $m_{a,N,\beta}$ tends to a finite positive limit as $a\to0$, then $(1-\lambda_{a,N,\beta})/a$ has the same limit (Lemma~\suppref{lemma.2.9}{S2.9}). Thus a vanishing dimensionless transfer gap is compatible with a finite physical mass. A common lower bound depends on the rate at which $\lambda_{a,N,\beta}$ approaches one.

\subsection{Spectral characterizations of a physical gap}

For a nonnegative self-adjoint $H$, write $E_H$ for its spectral measure, $P_0=E_H(\{0\})$ and $h[u,v]=\langle H^{1/2}u,H^{1/2}v\rangle$ on $\operatorname{Dom}(H^{1/2})$. A physical threshold may be the edge of a continuum of energies.

\resultheading{theorem.2.5}{Theorem}{Equivalent characterizations of a physical spectral gap}{S2.5}
\emph{Let $H\ge0$ be self-adjoint on $\mathcal H$, let $P_0=E_H(\{0\})$, and let $m>0$. The following statements are equivalent:}
\begin{align*}
 &\operatorname{spec}(H)\subset\{0\}\cup[m,\infty); \tag{2.5}\label{eq:main:2:5}\\
 &h[u,u]\ge m\|(I-P_0)u\|^2 \quad (u\in\operatorname{Dom}(h)); \tag{2.6}\label{eq:main:2:6}\\
 &\|e^{-tH}(I-P_0)\|\le e^{-mt} \quad (t\ge0); \tag{2.7}\label{eq:main:2:7}\\
 &\|(H+\lambda)^{-1}(I-P_0)\|\le (m+\lambda)^{-1}\quad(\lambda>0); \tag{2.8}\label{eq:main:2:8}\\
 &|\langle u,e^{-tH}(I-P_0)v\rangle|\le e^{-mt}\|u\|\,\|v\|
     \quad(u,v\in\mathcal H,\ t\ge0). \tag{2.9}\label{eq:main:2:9}
\end{align*}

\noindent\emph{Proof.}
Assume \eqref{eq:main:2:5}. For $u\in\operatorname{Dom}(h)$ let $\mu_u(B)=\langle u,E_H(B)u\rangle$. The spectral theorem gives
\begin{equation*}
 h[u,u]=\int_{[0,\infty)}\lambda\,d\mu_u(\lambda)
       =\int_{[m,\infty)}\lambda\,d\mu_u(\lambda).
 \tag{2.10}\label{eq:main:2:10}
\end{equation*}
The integral is at least $m\|(I-P_0)u\|^2$, giving \eqref{eq:main:2:6}. Conversely, if the spectrum meets $(0,m)$, then $E_H((0,m-\varepsilon])\ne0$ for some $\varepsilon>0$. Every nonzero vector $u$ in its range belongs to $\operatorname{Dom}(H^{1/2})$ and satisfies
\begin{equation*}
 h[u,u]\le(m-\varepsilon)\|u\|^2<m\|(I-P_0)u\|^2,
 \tag{2.11}\label{eq:main:2:11}
\end{equation*}
contradicting \eqref{eq:main:2:6}. Thus the spectral and variational statements are equivalent.

On $(I-P_0)\mathcal H$, the norms of the semigroup and resolvent are the suprema of their spectral multipliers $e^{-tE}$ and $(E+\lambda)^{-1}$. A lower spectral edge of at least $m$ gives \eqref{eq:main:2:7} and \eqref{eq:main:2:8}. Conversely, on a nonzero subspace $E_H((0,m-\varepsilon])\mathcal H$ each multiplier exceeds its proposed upper bound for positive $t$ or $\lambda$, respectively. Finally, \eqref{eq:main:2:9} is the matrix-element characterization of the norm bound \eqref{eq:main:2:7}.\hfill$\square$

In a stationary OS representation with a simple vacuum, subtracting the product of vacuum expectations from a translated two-point function inserts $I-P_0$. Equation~\eqref{eq:main:2:7} then bounds the connected correlation by $e^{-mt}$ times the physical quotient norms of the two centered classes (Corollary~\suppref{corollary.2.33}{S2.33}).

A cutoff path integral often yields only diagonal correlations, with a different prefactor for each insertion. The following criterion applies to such estimates.

\resultheading{proposition.2.6}{Proposition}{A dense-set criterion for a spectral gap}{S2.6}
\emph{Let $H\ge0$ be self-adjoint on $\mathcal H$, let $P_0=E_H(\{0\})$, and let $D\subset(I-P_0)\mathcal H$ be norm dense. Suppose that for some $m>0$, for every $v\in D$ there is a finite constant $C_v\ge0$, depending on $v$ in an arbitrary way, such that}
\begin{equation*}
 0\le\langle v,e^{-tH}v\rangle\le C_v e^{-mt},\qquad t\ge0 .
 \tag{2.12}\label{eq:main:2:12}
\end{equation*}
\emph{Then}
\begin{equation*}
 \operatorname{spec}(H)\subset\{0\}\cup[m,\infty),\qquad
 \|e^{-tH}(I-P_0)\|\le e^{-mt}\quad(t\ge0).
 \tag{2.13}\label{eq:main:2:13}
\end{equation*}

\noindent\emph{Proof.}
Let $\mu_v(B)=\langle v,E_H(B)v\rangle$ be the spectral measure of $H$ at $v$. Since $v\in(I-P_0)\mathcal H$, one has $\mu_v(\{0\})=0$. Fix $0<\lambda_0<m$. For every $t\ge0$, the spectral theorem and \eqref{eq:main:2:12} give
\begin{equation*}
 C_v e^{-mt}\ge\int_{(0,\infty)}e^{-t\lambda}\,d\mu_v(\lambda)
           \ge e^{-t\lambda_0}\mu_v((0,\lambda_0]).
 \tag{2.14}\label{eq:main:2:14}
\end{equation*}
Thus $\mu_v((0,\lambda_0])\le C_v e^{-(m-\lambda_0)t}$, and letting $t\to\infty$ shows that $\mu_v((0,\lambda_0])=0$. Hence $E_H([0,\lambda_0])v=0$. The projection $E_H([0,\lambda_0])$ is bounded and $D$ is dense in $(I-P_0)\mathcal H$, so $E_H([0,\lambda_0])(I-P_0)=0$. Letting $\lambda_0\uparrow m$ gives $E_H((0,m))=0$. The operator estimate in \eqref{eq:main:2:13} now follows from Theorem~\ref{res:main:theorem.2.5}.\hfill$\square$

The limit in \eqref{eq:main:2:14} is taken for each fixed $v$ before passing to the closure of $D$. Consequently $C_v$ need not be bounded on any approximating sequence. The exponent must be common to all $v\in D$, and density must hold after gauge projection and passage to the physical OS quotient. Decay in one channel constrains only the spectral components detected in that channel.

At fixed spacing the argument only uses unbounded physical times, so testing \eqref{eq:main:2:12} at $t=na$, $n\in\mathbb N$, suffices. A decay exponent $\kappa$ per step gives exponent $\kappa/a$ per unit physical time. Once the low-energy projection vanishes, \eqref{eq:main:2:7} holds at every $t\geq0$.

\subsection{The fixed-cutoff strong-coupling gap}

For a direct application, write $\mathcal D_d$ for the strong-coupling domain of \S~\suppref{section.6}{S6} in spacetime dimension $d$ and $\kappa_d(\beta)>0$ for its dimensionless clustering exponent. In the strong-coupling expansion \cite{r13,r54,r55}, the character coefficients and a volume-uniform polymer estimate bound the connected correlation of gauge-invariant Peter-Weyl observables by an exponential in the distance between their plaquette collars (Theorem~\suppref{theorem.6.24}{S6.24}). The prefactor can depend on the observables but is uniform in temporal extent, which permits passage to the stationary vacuum at fixed spatial size. For a one-slice observable and its time translate at separation $n$, the collar distance is at least $n-1$. Absorbing one exponential factor into the coefficient leaves the common decay rate $\kappa_d(\beta)$ per step.

These centered diagonal correlations are moments of a positive spectral measure for the normalized transfer. If the spectral measure of any controlled vector had positive mass strictly above $e^{-\kappa_d(\beta)}$, its moments would eventually exceed their exponential bound. Centered vectors obtained from the invariant Peter-Weyl algebra acting on the strictly positive vacuum are dense in the physical vacuum complement (Lemma~\suppref{lemma.6.30}{S6.30}). The spectral projection above this upper edge thus vanishes on that complement. Theorem~\suppref{theorem.6.31}{S6.31} gives, for $0<\beta\in\mathcal D_d$ and every spatial size $L$ (here $L$ denotes the size in the notation of that theorem),
\begin{equation*}
 \operatorname{spec}(H_{a,\beta,L})
 \subset\{0\}\cup[\kappa_d(\beta)/a,\infty).
 \tag{2.15}\label{eq:main:2:15}
\end{equation*}
The vacuum is simple at each finite spatial volume. At fixed $a$, Corollary~\suppref{corollary.6.33}{S6.33} gives the infinite-volume bound on $(\ker T)^\perp$ for the limiting transfer $T$. The logarithm defines a Hamiltonian on the entire Hilbert space precisely when $T$ is injective (Corollary~\suppref{corollary.3.27}{S3.27}). Passage from continuous to bounded Borel cylinders in the thermodynamic limit uses local domination: on a fixed bond set $B$, each conditional density with respect to product Haar measure is at most $e^{2\beta N_B}$, where $N_B$ counts plaquettes meeting $B$. An $L^1$ Haar approximation is therefore uniform over these local laws (Corollary~\suppref{corollary.6.25}{S6.25}).

At fixed $\beta\in\mathcal D_d$, the physical lower bound in \eqref{eq:main:2:15} grows as $a^{-1}$. A finite continuum threshold on the asymptotically free trajectory concerns a different sequence of bare couplings. To use a strong-coupling estimate there one must show that the exact blocked trajectory reaches an infrared domain on which a uniform spectral estimate holds, and then control its transport back to the full fine-scale Hilbert space.

\section{Exact blocking and the tuned ultraviolet trajectory}
\label{sec:blocking}

There are two questions at each change of scale. Which physical states does the block map retain, and which effective interactions determine their time evolution? For an exact map the retained states form a reducing subspace. A bound obtained from their effective interaction reaches the entire fine lattice only if the discarded states satisfy their own lower bound.

\subsection{The physical subspace retained by blocking}

Let $\mu$ be a reflection-positive, gauge-invariant fine-lattice law and $Q$ a Borel map to coarse configurations. The exact coarse law is $\mu'=Q_*\mu$. Suppose that $Q$ intertwines reflections, preserves positive-time support under pullback and is gauge equivariant, with every coarse gauge transformation induced by a fine one. Then the coarse law is gauge invariant, and for bounded coarse positive-time observables $F,G$ the reflected pairing of $F,G$ equals that of $F\circ Q,G\circ Q$ (Theorem~\suppref{theorem.7.11}{S7.11} in Appendix G).

Write $\mathcal H'$ and $\mathcal H$ for the completed coarse and fine
physical Hilbert spaces. By Theorem~\suppref{theorem.7.20}{S7.20} there is
an isometry $\mathcal J:\mathcal H'\to\mathcal H$, defined on quotient
classes by $\mathcal J[F]=[F\circ Q]$. Its range is closed and it
takes the normalized coarse vacuum $\Omega'$ to the fine vacuum $\Omega$.
Suppose that a coarse time translation $\tau'$ agrees under $Q$ with $b$
fine time translations $\tau$. The associated physical spacings are
$a'=ba$ and $a$. With $T'$ and $T$ the physical transfer contractions,
the intertwining and compression identities are
\begin{equation*}
 \mathcal J T'=T^{b}\mathcal J,\qquad T'=\mathcal J^*T^{b}\mathcal J .
 \tag{3.1}\label{eq:main:3:1}
\end{equation*}
Indeed the first equality holds on each coarse positive-time cylinder class
by translation covariance. Density extends it to the completed space.
Multiplication on the left by $\mathcal J^*$ gives the second equality.
If $T$ is positive and injective, the quadratic form of $T^b$ is
strictly positive on each nonzero vector. The second identity then
gives injectivity of $T'$. Spectral calculus defines the generators
$H=-a^{-1}\log T$ and $H'=-(ba)^{-1}\log T'$ in the same physical units.

\resultheading{proposition.7.25}{Proposition}{Exact blocking splits the physical spectrum}{S7.25}
In the setting of Theorems~\suppref{theorem.7.21}{S7.21} and \suppref{theorem.7.24}{S7.24}, put
\begin{equation}
 \mathcal M=\mathcal J\mathcal H',\qquad
 \Pi_c=\mathcal J\mathcal J^*,\qquad \Pi_e=I-\Pi_c .
\end{equation}
Then $\mathcal M$ reduces $T^b$ and $H=-(ba)^{-1}\log T^b$, and
\begin{equation*}
 \operatorname{spec}(H)=\operatorname{spec}(H')
 \cup\operatorname{spec}\!\left(H\big|_{\mathcal M^\perp}\right).
 \tag{3.2}\label{eq:main:3:2}
\end{equation*}
If $\ker H'=\mathbb C\Omega'$ and
$H|_{\mathcal M^\perp}\geq\gamma_H I$ for some $\gamma_H>0$, then
$\ker H=\mathbb C\Omega$ and
\begin{equation*}
 m(H)=\min\{m(H'),\gamma_H^{\mathrm{exact}}\},\qquad
 \gamma_H^{\mathrm{exact}}=
 \inf\operatorname{spec}\!\left(H\big|_{\mathcal M^\perp}\right)\geq\gamma_H .
 \tag{3.3}\label{eq:main:3:3}
\end{equation*}
Here an absent nonvacuum block is assigned lower edge $+\infty$.
In particular, lower bounds $m(H')\geq m'$ and $H|_{\mathcal M^\perp}\geq
\gamma I$ imply $m(H)\geq\min\{m',\gamma\}$. For every exact pullback
both defects in (\suppref{equation.7.91}{S7.91}) vanish, without a cyclicity
assumption. Under site reflection, suppose additionally that the coarse
spatial time-zero variables depend only on fine spatial time-zero
variables. Then $\Pi_c$ commutes with $T$ and with multiplication by every
bounded gauge-invariant coarse time-zero observable pulled back to the
fine space. The cyclic subspace of $\Omega$ for the algebra generated by
these operators is contained in $\mathcal M$. If that subspace is dense,
$\mathcal J$ is unitary and $H'=\mathcal J^*H\mathcal J$.

\noindent\emph{Proof.} Equation~\eqref{eq:main:3:1} makes $\mathcal M$ invariant under the self-adjoint $T^b$, hence reducing. Its projection commutes with $T=(T^b)^{1/b}$ and with the spectral calculus defining $H$. On $\mathcal M$, $\mathcal J$ gives a unitary equivalence with $H'$. The direct sum gives \eqref{eq:main:3:2} and the minimum in \eqref{eq:main:3:3}. Under site reflection the pulled-back time-zero multipliers and their adjoints are bounded and preserve $\mathcal M$, by the reflected-norm identity below. Their joint cyclic subspace with $T$ therefore lies in $\mathcal M$. A measure-preserving symmetry that respects the physical positive-time algebra, commutes with reflection and translations, and fixes $Q$ acts identically on $\mathcal M$. If its action on the physical Hilbert space is nontrivial, the range is proper.\hfill$\square$

For a forward estimate in physical time, write
$P'$ and $P$ for the projections onto the spans of the two normalized
vacua. Isometry and the vacuum identity give
$\mathcal J P'=P\mathcal J$ and
$\mathcal J(I-P')=(I-P)\mathcal J$. Let the fine theory have a unique
vacuum and no spectrum strictly between zero and $m>0$. Functional
calculus gives $T^b\leq P+e^{-bam}(I-P)$. If $v$ is a centered
coarse vector, then $\mathcal Jv$ is centered at the fine scale and
has the same norm. Thus
\begin{equation*}
 \langle v,T'v\rangle
 =\langle\mathcal Jv,T^b\mathcal Jv\rangle
 \leq e^{-bam}\|v\|^2 .
 \tag{3.4}\label{eq:main:3:4}
\end{equation*}
The coarse one-step form divided by $ba$ is therefore at least $(1-e^{-bam})/(ba)$ on centered vectors, and the coarse Hamiltonian threshold is at least $m$. To pass a coarse estimate in the opposite direction requires control on $\mathcal M^\perp$.

For the cyclicity criterion one needs time-zero multiplication to act on the physical quotient. For a bounded gauge-invariant coarse
time-zero function $g$, put $h=g\circ Q$ and
$k=(\|h\|_\infty^2-|h|^2)^{1/2}$. Both are functions of fine time-zero
variables under the support hypothesis. Site reflection fixes those
variables. For every positive-time class represented by $F$, reflection
positivity gives
\begin{equation}
 \|h\|_\infty^2\|[F]\|_{\rm OS}^2-\|[hF]\|_{\rm OS}^2
       =\|[kF]\|_{\rm OS}^2\geq0 .
\end{equation}
Thus multiplication by $h$ preserves null vectors and extends to a
bounded operator $M_h$ with $\|M_h\|\leq\|h\|_\infty$. The OS pairing
gives $M_h^*=M_{\bar h}$. On coarse cylinder classes,
$M_h\mathcal J[F']=\mathcal J[gF']$, and the same identity holds for
$\bar g$. By density the range is invariant under the multiplier and its
adjoint. The cyclicity condition therefore uses the pulled-back coarse
time-zero multipliers. A fine observable that distinguishes two fine
configurations with the same image under $Q$ need not preserve the
range.

A chain of surjective pullbacks identifies the two endpoint Hamiltonians unitarily. At a step with proper range the cross block still vanishes, but the energy on $\mathcal M^\perp$ can be arbitrarily small. At the matching scale the embedded space will instead consist of observables of a single coarse time slice. Time evolution can move these observables out of the slice space, giving a nonzero cross block there.

\subsection{The full effective interaction}

At the cutoff the reference law is product Haar measure. An exact block step pushes this law forward together with the interacting law. The new reference can itself be correlated, so locality must be established both for the effective density and for any contribution from that reference. For the independent straight-path block map, Theorems~\suppref{theorem.7.45}{S7.45}-\suppref{theorem.7.46}{S7.46} give a conditional polymer representation in a convergent strong-coupling domain. Hypothesis~\suppref{hypothesis.8.13}{S8.13} asks for the corresponding control along the tuned trajectory, through a number of scales that diverges as the cutoff is removed.

The scale index $k$ increases from the cutoff toward a fixed physical scale. Relevant coordinates expand in this direction, while irrelevant coordinates evolve from the Wilson cutoff data. The effective interaction must remain in a closed space at each scale. Its irrelevant part must contract, large-field histories must be summable, and physical-time normalization must leave summable errors in the spectral comparisons. The separation of small and large fields follows the approach of Ba\l{}aban~\cite{r15,r16,r17,r27,r67}.

At each scale a localizer extracts the noncontracting gauge-invariant
directions. The complementary interaction is measured by a norm on
activities supported on connected sets of blocks. Exact covariance
propagates gauge invariance through extraction and blocking. Completeness
of the extracted coordinates is additional content: Hypothesis~\suppref{hypothesis.8.23}{S8.23}
requires that every allowed local direction of nonnegative scaling
index is represented and that the remaining invariant functionals obey
the stable estimate. A local gauge-fixed calculation must recover this
invariant map and its identities. The large-field condition,
Hypothesis~\suppref{hypothesis.8.19}{S8.19}, concerns histories of exceptional blocks across scales.
The summability estimate is for
connected histories attached to a fixed observable, uniformly in the
volume and depth. A bound for one favorable small-field chart would
leave these other contributions to the exact expectation uncontrolled.

The summability criterion follows by rooting each connected multiscale history at the support of the observable. On a graph of bounded degree, a depth-first tour of a spanning tree traverses each edge twice, so the number of rooted histories grows at most exponentially with their size. If the decay of the Wilson activities exceeds this growth and the prescribed exponential weight, summing over sizes and the finite root support gives a bound uniform in volume and depth (Theorem~\suppref{theorem.8.17}{S8.17}). Hypothesis~\suppref{hypothesis.8.19}{S8.19} requires this decay for a decomposition whose sum reproduces the original measure.

\resultheading{theorem.8.38}{Theorem}{Conditional all-scale construction}{S8.38}
Assume the exact one-step pushforward identities of Section~\suppref{section.7}{S7} and Hypotheses~\suppref{hypothesis.8.13}{S8.13}, \suppref{hypothesis.8.19}{S8.19}, \suppref{hypothesis.8.23}{S8.23} and~\suppref{hypothesis.8.35}{S8.35}, with the same
marginal family and physical state identifications. Then, on every finite
horizon $0\leq k\leq N$, there is a unique tuned relevant initial
coordinate for the prescribed physical terminal condition and cutoff
stable and large-field data. The trajectory satisfies the finite-horizon
bound of Theorem~\suppref{theorem.8.12}{S8.12}, uniformly in volume and depth. Its inter-horizon
compatibility is the compatibility required in Hypothesis~\suppref{hypothesis.8.13}{S8.13}. Connected
large-field histories attached to a fixed local observable are absolutely
summable uniformly in volume and renormalization depth. Every effective interaction
and extracted coordinate is gauge invariant, and every noncontracting
local invariant direction is represented.

A positive Hamiltonian form bound propagates forward under Hypothesis~\suppref{hypothesis.8.35}{S8.35} if the accumulated losses leave the uniform positive margin in (\suppref{equation.8.124}{S8.124}). Propagating a terminal bound back to the fine Wilson Hamiltonian requires Hypotheses~\suppref{hypothesis.8.33}{S8.33} and~\suppref{hypothesis.8.34}{S8.34}. Let $T_k$ be the transfer contraction at scale $k$, with $a_{k+1}=b_k a_k$, and let $\Pi_{e,k}$ project onto the complement of $\mathcal J_k\mathcal H_{k+1}$ in $\mathcal H_k$. On every nonzero complement we require
\begin{equation*}
 a_{k+1}^{-1}\langle w,(I-T_k^{b_k})w\rangle
 \geq\gamma_{\rm elim}\|w\|^2,
 \qquad w\in\Pi_{e,k}\mathcal H_k .
 \tag{3.5}\label{eq:main:3:5}
\end{equation*}
The constant is independent of cutoff, spatial volume, depth, boundary
data, large-field history and gauge-orbit stratum. Hypothesis~\suppref{hypothesis.8.34}{S8.34} imposes
compatibility of this constant with the coarse one-step form
bounds at the intermediate scales. Its residual bound (\suppref{equation.8.122}{S8.122}) leaves a
strictly positive uniform margin after all reverse comparisons. The
physical time step enters even for an approximate operator comparison:
if the two coarse transfer contractions differ by operator norm
$\epsilon_k$, division by $a_{k+1}$ converts that error into a physical
form error. A fixed dimensionless precision would yield an increasing
physical error at small spacing. For exact steps the compression and
cross defects both vanish. Their vanishing leaves \eqref{eq:main:3:5} in force
wherever the range is proper.

\subsection{A mixed boundary problem for the Wilson family}

Fix a blocking factor $L>1$, a physical normalization length
$a_{\rm phys}$ and a horizon $N$. Write $a_{\rm cut,N}=L^{-N}a_{\rm phys}$
and $a_{k,N}=L^k a_{\rm cut,N}$ for the spacing at scale $k$. In the
ultraviolet chart, $r_{k,N}$ contains the relevant local coordinates,
$u_{k,N}$ is the marginal gauge coupling in the specified normalization
and $K_{k,N}$ is the irrelevant polymer activity. The Wilson action
and the required counterterms prescribe $K_{0,N}$ at the cutoff end.
The prescribed physical target fixes the relevant and marginal
coordinates at the other end, $r_{N,N}=r_{\rm phys}$ and
$u_{N,N}=u_{\rm phys}$. These conditions determine which bare relevant
coordinates and bare marginal coupling must be chosen. The construction
uses a forward evolution for irrelevant data and a backward boundary
condition for expanding relevant coordinates. It requires no inverse for
the full map on the irrelevant Banach space.

The calibration of $u_{k,N}$ by a gauge-invariant observable must be invertible on the effective-interaction chart. In the coarse-graining direction its recursion is
\begin{align*}
 u_{k+1,N}
 &=u_{k,N}+\beta_0 u_{k,N}^3+\beta_1^{\rm cg}u_{k,N}^5
   +R_{k,N}^{\beta}(r_{k,N},K_{k,N};u_{k,N}),\notag\\
 |R_{k,N}^{\beta}|
 &\leq C_R u_{k,N}^7 .
 \tag{3.6}\label{eq:main:3:6}
\end{align*}
In the continuum-action normalization of Hypothesis~\suppref{hypothesis.9.26}{S9.26} the leading
coefficient is $\beta_0=b_0(G)\log L$, with
$b_0(G)=11C_2(G)/(3(4\pi)^2)>0$ and $C_2(G)$ the adjoint Casimir
in that normalization. The remainder estimate includes the dependence
on the relevant and irrelevant sectors and is uniform in volume, cutoff,
horizon, scale and controlled sector coordinates. The perturbative
coefficient \cite{r3,r4} and the existence of that remainder for the exact
Wilson map are distinct ingredients.

The coupled boundary problem includes feedback of the sectors into the
marginal recursion. Lower and upper scalar evolutions using the
remainder bound give a marginal envelope with fixed terminal value.
The fourth powers of the upper envelope are summable with a bound
uniform in $N$. In the resulting weighted norm the finite Green map
propagates stable sources forward and solves for the expanding
coordinates backward. Its Lipschitz constant must remain below one
by a fixed margin, including the feedback of the marginal solution
(Theorem~\suppref{theorem.9.30}{S9.30} and inequality~(\suppref{equation.9.152}{S9.152})). This gives a unique
controlled mixed-boundary solution. A second transversality condition
makes the initial coordinates of that solution accessible by adjusting
the bare Wilson parameters. Both steps require estimates uniform in
the horizon. A solution of the boundary equations in an abstract chart
could otherwise fail to correspond to a bare theory in the specified
family.

Uniformity comes from the marginal recursion in the variable $u^{-2}$. Its one-step derivative differs from one by $O(u^4)$, and the fourth powers are summable independently of the number of steps. The product of derivatives therefore stays bounded as the cutoff recedes. The \suppref{detail.lattice.ultraviolet}{finite-horizon Green map} in Appendix I makes this estimate explicit and bounds the response of the coupled relevant and irrelevant coordinates.

A separate finite-dimensional equation identifies the resulting initial coordinates with those of the bare action (Hypothesis~\suppref{hypothesis.9.31}{S9.31}). The pure plaquette action has a single adjustable coupling. If the chart contains additional independent relevant parameters, the required identification with this one-parameter family must be proved, for example by exact identities eliminating the apparent extra directions. Solvability in the larger chart alone gives only a trajectory for that larger family.

\resultheading{theorem.9.33}{Theorem}{Tuned asymptotically free ultraviolet trajectory}{S9.33}
Assume Hypotheses~\suppref{hypothesis.9.25}{S9.25}, \suppref{hypothesis.9.26}{S9.26}, \suppref{hypothesis.9.28}{S9.28}, \suppref{hypothesis.9.31}{S9.31}, and \suppref{hypothesis.9.32}{S9.32},
with the target threshold satisfying (\suppref{equation.9.152}{S9.152}). For an explicitly parameter-dependent update impose the joint regularity and the uniform sum of direct derivatives in Theorem~\ref{thm:ch8-coupled-stable-graph} at the fixed positive target. Then every admissible fixed
target $u_{\rm phys}$ and relevant terminal datum determines a unique
$C^1$ tuned bare family in the bounded bare-parameter chart of Hypothesis~\suppref{hypothesis.9.31}{S9.31} on all finite horizons. Its exact coarse-graining
trajectory starts at $a_{\rm cut,N}$, ends at $a_{\rm phys}$, and satisfies
\begin{equation*}
 u_{0,N}^{-2}=2 b_0(G)\log(a_{\rm phys}/a_{\rm cut,N})+
 O\!\left(\log\log(a_{\rm phys}/a_{\rm cut,N})\right)
 \tag{3.7}\label{eq:main:3:9}
\end{equation*}
as $N\to\infty$ with the target fixed. In particular the bare marginal
coupling tends to zero. The relevant and irrelevant sectors obey
\begin{equation*}
 \|r_{k,N}\|+\|K_{k,N}\|\leq C u_{k,N}^{p},
 \qquad 0\leq k\leq N .
 \tag{3.8}\label{eq:main:3:10}
\end{equation*}
The bounds are uniform in volume and horizon, with a possible dependence of the asymptotic constant on the fixed target. The data at successive cutoffs agree at common scales exactly or up to the stipulated summable errors.

Here $p>2$ is the exponent of the sector weights. The leading logarithm
comes from summing the increments of the inverse squared coupling.
The fourth powers of the couplings have a uniformly bounded sum;
the sum of their squares produces the subleading logarithm
(proof of Theorem~\suppref{theorem.9.33}{S9.33}). Under exact compatibility,
adding one finer cutoff and then blocking once produces the same
effective interactions, state, observable normalization and physical-time
transfer data at common scales. Under the defective alternative,
Hypothesis~\suppref{hypothesis.9.31}{S9.31} bounds successive differences by a summable sequence
independent of spatial volume, including the indicated bounds for
distribution pairings and semigroup data on the common comparison core.
Summation makes each specified datum Cauchy at a fixed physical scale.
Identification of its continuum field content and control of its
vacuum-orthogonal spectrum still require their own hypotheses. The
remaining dynamical question is whether the exact family reaches a
matching scale with a strictly positive lower bound on the full physical
transfer form.

\section{Ultraviolet-to-infrared mass generation}
The running coupling fixes a physical scale $\Lambda_{\rm RG}$. To obtain a mass bound, the matching-scale Hamiltonian must assign energy at least a common positive multiple of $\Lambda_{\rm RG}$ to every normalized state orthogonal to the vacuum. A reversible time-slice transition gives one sufficient criterion, and localization of the Hamiltonian gives another. Each criterion uses the effective action reached by the same tuned Wilson trajectory.

\subsection{The physical scale fixed by the trajectory}
Write $n$ for the number of steps from the terminal reference scale toward the ultraviolet cutoff, and $a_n=a_{\rm phys}L^{-n}$, with blocking factor $L>1$. Under exact horizon compatibility, the inverse squared coupling at this common scale has one value $y_n=u_{N-n,N}^{-2}$ for every horizon $N\geq n$. These values are taken along the constructed trajectory at successive resolutions. The comparison uses only the scalar coupling. Definition~\suppref{definition.10.3}{S10.3} gives the recursion
\begin{equation}
 y_{n+1}=y_n+2\beta_0+\frac{c_{\rm rec}}{y_n}+r_n,
 \qquad |r_n|\leq\frac{C_R}{y_n^2}.
 \tag{4.1}\label{eq:main:4:1}
\end{equation}
Here $\beta_0>0$ is the leading coefficient for this step, $c_{\rm rec}$ the coefficient of the first reciprocal correction, and $C_R\geq0$ a uniform remainder bound. If the initial $y_0$ is at least the weak-coupling threshold of Lemma~\suppref{lemma.10.4}{S10.4}, each increment lies between $\beta_0$ and $3\beta_0$. In particular, $y_n\geq y_0+\beta_0 n$.

\resultheading{theorem.10.5}{Theorem}{Dimensionally transmuted scale}{S10.5}
Put
\begin{equation}
 c_L=\frac{\log L}{2\beta_0},\qquad
 \theta=\frac{c_{\rm rec}\log L}{4\beta_0^2},
 \qquad \Lambda_n=a_n^{-1}e^{-c_Ly_n}y_n^\theta .
\end{equation}
Under the preceding bounds $\Lambda_n$ has a finite strictly positive limit $\Lambda_{\rm RG}$. For the finite-horizon family the corresponding assertion holds for the cutoff quantity built from $a_{{\rm cut},N}$ and $u_{0,N}^{-2}$ under either compatibility alternative in Hypothesis~\suppref{hypothesis.9.31}{S9.31}, with the terminal coupling and remainder bounds of Theorem~\ref{res:main:theorem.9.33}.

\smallskip\noindent\emph{Proof.}
The factor $a_n^{-1}$ grows by $L$ at each step. Write $d_n=y_{n+1}-y_n$. Since $d_n$ is bounded, expanding $\log(1+d_n/y_n)$ gives $2\beta_0/y_n+O(y_n^{-2})$. For $\ell_n=\log\Lambda_n$, the increment is therefore
\begin{equation}
 \ell_{n+1}-\ell_n
 =\log L-2\beta_0 c_L+
   \frac{-c_Lc_{\rm rec}+2\beta_0\theta}{y_n}
   +O(y_n^{-2}) .
\end{equation}
The choices of $c_L$ and $\theta$ cancel the constant and reciprocal terms. Since $y_n\geq y_0+\beta_0 n$, the increments of $\ell_n$ are absolutely summable. Exponentiation gives a finite strictly positive limit.

Under summable horizon defects, the scalar values on overlapping horizons may differ. Compare instead the cutoff quantity on horizon $N$ with the adjacent trajectory on horizon $N+1$ at the \emph{same} spacing. The common-scale discrepancy of inverse squared couplings is bounded by a constant times the summable horizon error $d_N^{\rm hor}$. The derivative of $-c_Ly+\theta\log y$ is bounded throughout the controlled range. Together with the scalar-step calculation this bounds the difference of the adjacent cutoff logarithms by $C(d_N^{\rm hor}+(N+1)^{-2})$, as in (\suppref{equation.10.22}{S10.22}). Absolute summability again yields a positive physical scale. This proves the assertion under both compatibility hypotheses.\hfill$\square$

The scalar argument applies at each spatial volume. The matching hypothesis requires a common physical normalization for $\Lambda_{\rm RG}$ across those volumes.

\subsection{Conductance and localization at the matching scale}
At scale $k$, let $T_k$ be the normalized physical transfer operator, $a_k$ the physical time of one step, and $\mathcal H_k$ the physical Hilbert space. On the conductance branch fix an integer $b\geq1$ independently of cutoff and volume, and set $\tau_k=ba_k$. Write $(X_k,\mu_k)$ for the space of gauge orbits of spatial time-zero configurations with its stationary probability law. Write $J_1$ for the single-slice isometry in the matching comparison; the pullbacks $J_k$ at earlier blocking steps act between different Hilbert spaces. This single-slice isometry maps $L^2(X_k,\mu_k)$ into $\mathcal H_k$ and sends the constant function $1$ to the normalized vacuum $\Omega_k$. The compressed operator $P_b=J_1^*T_k^bJ_1$ acts by conditional expectation of the end-slice observable given the starting slice. The stationary two-time law makes $P_b$ a reversible Markov operator even when the single-slice range is proper (Lemma~\suppref{lemma.7.31}{S7.31} and Hypothesis~\suppref{hypothesis.10.18}{S10.18}).
The physical form on the slice is
\begin{equation}
 \mathcal E_k^{\rm step}(f,f)
   =\tau_k^{-1}\langle f,(I-P_b)f\rangle
   =\tau_k^{-1}\langle J_1 f,(I-T_k^b)J_1 f\rangle .
 \tag{4.2}\label{eq:main:4:2}
\end{equation}
This identity fixes which transition the intercell conductance and the local comparisons must describe.

At each finite spatial volume use a finite partition with positive cell masses $p_i$ and normalized cell measures $\mu_i$. Cells of both the controlled and large-field regions participate. Write $\bar f_i$ for the mean of $f$ in the $i$th cell. The variance splits into $W=\sum_i p_i\operatorname{Var}_{\mu_i}(f)$ and $C=\operatorname{Var}_p(\bar f)$, where $p=(p_i)$.

The within-cell inequality must control the variance of the whole cell. A conditional estimate at fixed exterior can miss every fluctuation of the exterior itself. One sufficient local input on a controlled cell is a comparison with a Neumann heat step on a convex coordinate block whose diameter and density oscillation are uniformly bounded~\cite{r74,r75}. The \suppref{detail.lattice.cells}{heat-kernel comparison in Appendix J} gives the constant and states the identification of measures required to use it on the cell.

Let $\ell_{\rm ctrl}$ and $\ell_{{\rm LF},*}$ be the dimensionless lower bounds on within-cell relaxation in (\suppref{equation.10.71}{S10.71})-(\suppref{equation.10.73}{S10.73}), and $\operatorname{Cond}_*$ a lower bound on conductance of the kernel projected onto the cell indices using the stationary two-time edge law. The reversible-kernel Cheeger estimate supplies the dimensionless coarse bound $\operatorname{Cond}_*^2/2$. The form comparison \eqref{eq:main:4:5} bounds the sum of the cell energies and the energy of the cell means by $A_*$ times the physical slice energy plus $\delta_{{\rm gl},*}W/\tau_k$. Here $A_*>0$ and $\delta_{{\rm gl},*}\geq0$ are uniform comparison constants for these kernels. The finite-partition estimate requires the positive margin
\begin{equation}
 q_* = \min\{\ell_{\rm ctrl},\ell_{{\rm LF},*},
                 \operatorname{Cond}_*^2/2\}
                -\delta_{{\rm gl},*}>0 .
 \tag{4.3}\label{eq:main:4:3}
\end{equation}
Consequently $\mathcal E_k^{\rm step}(f,f)\geq
\lambda_{{\rm dec},k}\operatorname{Var}_{\mu_k}(f)$ with
$\lambda_{{\rm dec},k}=q_* /(A_*\tau_k)$. Corollary~\suppref{corollary.10.19}{S10.19} proves this bound on the image of $J_1$. Transport from that image to the full Hilbert space at this same scale is part of the matching hypothesis below.

\paragraph{Derivation of the slice bound.}
Let $M_k(dx,dy)=\mu_k(dx)P_b(x,dy)$ be the symmetric joint law of the two slices. The projected transition matrix satisfies $p_i\overline K_k(i,j)=M_k(X_{i,k}\times X_{j,k})$. For any union of cells of mass in $(0,1/2]$, the outgoing stationary flow divided by that mass is its conditional escape probability in one step. The conductance of $\overline K_k$ is the infimum over all such unions, including those of arbitrarily small positive mass along the family.

For a nonnegative $g$ supported on mass at most one half, integrate the conductance bound for the superlevel sets of $g^2$. This bounds the edge integral of $|g(i)^2-g(j)^2|$ from below. The factorization $|g(i)-g(j)|\,|g(i)+g(j)|$ and Cauchy-Schwarz give the opposite bound in terms of the square root of the edge energy and $\|g\|$. For a real function subtract a median and apply the estimate to its positive and negative parts. Their energies sum to at most the original energy, and centering at the mean minimizes the squared distance to a constant. Applying the real estimate to both parts of a complex function gives the same bound. With physical duration $\tau_k$, the Cheeger inequality (Theorem~\suppref{theorem.10.17}{S10.17} and ref.~\cite{r79}) reads
\begin{equation}
 \mathcal E^{\rm phys}_{c,k}(g,g)\geq
   \frac{\operatorname{Cond}(\overline K_k)^2}{2\tau_k}
     \operatorname{Var}_{p}(g).
 \tag{4.4}\label{eq:main:4:4}
\end{equation}
The factor $\tau_k^{-1}$ is necessary when the discrete comparisons at different matching scales represent different physical times.

\hypertarget{letter.cellcomparison}{}

We use the variance decomposition for reversible kernels \cite{r77,r78} with the bounded within-cell forms of Hypothesis~\suppref{hypothesis.10.18}{S10.18}. The functions $f-\bar f_i$ have zero conditional means and are orthogonal in the global space to all functions constant on each cell. Hence $W+C=\operatorname{Var}_{\mu_k}(f)$. The comparison for the physical cell kernels reads
\begin{equation}
 \sum_i p_i\mathcal E_{i,k}^{\rm step}(f,f)+
 \mathcal E_{c,k}^{\rm phys}(\bar f,\bar f)
 \ \leq\ A_*\mathcal E_k^{\rm step}(f,f)
     +\frac{\delta_{{\rm gl},*}}{\tau_k}\,W .
 \tag{4.5}\label{eq:main:4:5}
\end{equation}
The within-cell estimates control $W$ on every cell with $p_i>0$, including every member of the large-field partition. The bound on the coarse form controls $C$. After multiplication by $\tau_k$, the left side is therefore at least the minimum of the three dimensionless constants in \eqref{eq:main:4:3} times $W+C$. On the right $W\leq W+C$, so the error is absorbed with the indicated strictly positive margin $q_*$. All the inequalities refer to the full $L^2(\mu_k)$ space. The comparison must hold also for functions varying both within cells and between them. No choice of representatives for individual gauge orbits is used in this argument. Theorem~\suppref{theorem.10.14}{S10.14} gives the same proof for general finite partitions.

Injectivity and positivity of $T_k$ give $\langle f,P_b f\rangle>0$ for every nonzero $f$. Since the centered slice space is nonzero, the lower edge of the centered form of $(I-P_b)/\tau_k$ is strictly less than $1/\tau_k$. In particular $0<\tau_k\lambda_{{\rm dec},k}<1$, as required for the logarithm in (\suppref{equation.10.80}{S10.80}). At the matching scale $k=K$, write $\tau=ba_K$, $\Pi_c=J_1J_1^*$ and $\Pi_e=I-\Pi_c$. A centered vector decomposes as $v+w$ with $v$ in the single-slice range and $w$ orthogonal to it. The vacuum lies in this range, so $v$ is centered. For a target mass $m$, put $h_\tau(m)=(1-e^{-\tau m})/\tau$. The form of $(I-T_K^b)/\tau-h_\tau(m)I$ has an off-diagonal block of norm $\|\Pi_cT_K^b\Pi_e\|/\tau$. Subtracting $h_\tau(m)$ from the diagonal estimates gives a real symmetric lower-bound matrix on $(\|v\|,\|w\|)$. Its diagonal and determinant conditions are precisely those in Hypothesis~\ref{res:main:hypothesis.10.33}. If the range is the entire space, the retained estimate suffices.

The second branch combines a partition-of-unity estimate for the Hamiltonian form (IMS localization \cite{r80}) with a Feshbach block estimate \cite{r81,r82}. It uses a gauge-invariant orthogonal decomposition $\mathcal H=\mathcal H_P\oplus\mathcal H_Q$ with $\Omega\in\mathcal H_P$. Hypothesis~\suppref{hypothesis.10.23}{S10.23} requires that the restriction $\mathcal E_P$ of the Hamiltonian form to $\mathcal H_P$ be densely defined, closed and nonnegative. The localization operators preserve its domain. The local coercivity constant $\lambda_{\rm loc}$, the loss $r_{\rm IMS}$ from localization, and the constant $C_c$ controlling the localized vacuum components must satisfy (\suppref{equation.10.92}{S10.92})-(\suppref{equation.10.95}{S10.95}) and (\suppref{equation.10.102}{S10.102}). In particular $\lambda_{\rm loc}\geq\widehat\lambda\Lambda_{\rm RG}$, $r_{\rm IMS}\leq\widehat r\Lambda_{\rm RG}$ and $C_c\leq\widehat C/\Lambda_{\rm RG}$ with $\widehat\lambda>\widehat r\geq0$. Summation of the local inequalities then yields $A\geq\widehat\alpha\Lambda_{\rm RG}$ on $\mathcal H_P\ominus\mathbb C\Omega$, where $A$ is the operator associated with $\mathcal E_P$ and $\widehat\alpha=(\widehat\lambda-\widehat r)/(1+\widehat\lambda\widehat C)$. The control of the locally constant components is essential even for a vector whose global mean vanishes.

Hypothesis~\suppref{hypothesis.10.27}{S10.27} requires a self-adjoint Hamiltonian with diagonal blocks $A,D$ on their direct-sum domain and a bounded off-diagonal block $B:\mathcal H_Q\to\mathcal H_P$. Assume $D\geq\widehat\gamma\Lambda_{\rm RG}I$, $B^*\Omega=0$, $\|B\|\leq\widehat\varepsilon\Lambda_{\rm RG}$ and $\widehat\varepsilon^2<\widehat\alpha\widehat\gamma$, with the stated uniformity in cutoff, volume and depth. Bounding the cross term on a vector $(p,q)\perp(\Omega,0)$ reduces the full lower bound to the smaller eigenvalue of a real symmetric two-dimensional matrix. Corollary~\suppref{corollary.10.29}{S10.29} gives $m_{\rm match}\geq\widehat m_{\rm block}\Lambda_{\rm RG}$, with
\begin{equation}
 \widehat m_{\rm block}=
 \frac{\widehat\alpha+\widehat\gamma-
   \sqrt{(\widehat\alpha-\widehat\gamma)^2+4\widehat\varepsilon^2}}{2}>0 .
 \tag{4.6}\label{eq:main:4:6}
\end{equation}
Here the high-sector projection belongs to the chosen decomposition of the matching Hamiltonian. Its construction does not identify it with the projection complementary to the single-slice isometry, or with a projection eliminated by an earlier exact blocking step (Remark~\suppref{remark.10.28}{S10.28}).

\paragraph{Localization and the high-sector coupling.}
For a centered $p$ in the low-sector form domain, the intrinsic localization operators $\chi_\alpha$ preserve the form domain and obey $\sum_\alpha\|\chi_\alpha p\|^2=\|p\|^2$. The form estimate on each patch can lose its local vacuum component $\ell_\alpha(p)$. Hypothesis~\suppref{hypothesis.10.23}{S10.23} requires all the local vacuum losses combined to satisfy $\sum_\alpha|\ell_\alpha(p)|^2\leq C_c\mathcal E_P(p,p)$. Summing the patch inequalities and deducting the localization error gives the estimate of Theorem~\suppref{theorem.10.22}{S10.22},
\begin{equation}
 \mathcal E_P(p,p)\ \geq   (\lambda_{\rm loc}-r_{\rm IMS})\|p\|^2
    -\lambda_{\rm loc}C_c\mathcal E_P(p,p).
\end{equation}
Absorbing the last term yields the low-sector bound claimed above. For fixed $C_c\geq0$ the ratio $(\lambda_{\rm loc}-r_{\rm IMS})/(1+\lambda_{\rm loc}C_c)$ increases with $\lambda_{\rm loc}$, so the substitution of its certified lower value in (\suppref{equation.10.102}{S10.102}) gives the stated $\widehat\alpha$. The localization functions depend only on gauge-invariant local curvature data, and the form commutators have to be bounded by the exact renormalization locality estimates. If one attempts to supply $\lambda_{\rm loc}$ using a bounded-block reference diffusion, one must identify its measure and centered space with those being localized and verify domination by the physical localized form. In that case (\suppref{equation.10.103}{S10.103}) gives a sufficient quantitative compatibility test. Otherwise local coercivity is one of the independent inputs in this branch.

The effect of the high sector on the low spectrum can also be expressed through its resolvent. Let $z$ belong to the resolvent set of the high block $D$ and set $R_D(z)=(D-z)^{-1}$. In the equation $(H-z)(p,q)=0$ the high component is then fixed by $q=-R_D(z)B^*p$. Substitution in the low equation produces the energy-dependent operator
\begin{equation}
 F_P(z)=A-z-BR_D(z)B^* .
 \tag{4.7}\label{eq:main:4:7}
\end{equation}
The block factorization in (\suppref{equation.10.108}{S10.108}) has invertible triangular outer factors and diagonal middle blocks $F_P(z)$ and $D-z$. Consequently invertibility of the full operator is equivalent to invertibility of $F_P(z)$. The correction $BR_D(z)B^*$ depends on the cross coupling and the high-sector resolvent. The condition $B^*\Omega=0$ annihilates this correction on the vacuum but leaves its action on other low states unconstrained.

For $(p,q)\perp(\Omega,0)$ the cross term is bounded below by $-2\widehat\varepsilon\Lambda_{\rm RG}\|p\|\|q\|$. Combining it with the diagonal bounds gives the smaller eigenvalue \eqref{eq:main:4:6} in units of $\Lambda_{\rm RG}$. The determinant condition in Hypothesis~\suppref{hypothesis.10.27}{S10.27} makes this value positive for every relative orientation of $p$ and $q$. When the low sector reduces $H$, one obtains the smaller of the two diagonal lower bounds.

\subsection{Matching hypothesis and reverse transport}
\resultheading{hypothesis.10.33}{Hypothesis}{Ultraviolet-to-infrared matching for the Wilson family}{S10.33}
For every sufficiently small cutoff spacing $a=a_{{\rm cut},N}$, the compatible finite-horizon trajectory of Theorem~\ref{res:main:theorem.9.33} extends in the coarse-graining direction to a matching scale $k_*(a)$ without leaving the exact all-scale renormalization domain. Its terminal normalization and either exact or the stated summably defective horizon compatibility give the strictly positive cutoff-independent scale $\Lambda_{\rm RG}$ by Theorem~\ref{res:main:theorem.10.5}; an exactly identical scalar reciprocal sequence is used only in the exact case. The terminal coupling lies in the controlled weak-coupling range of Theorem~\ref{res:main:theorem.10.5}. Assume that $\Lambda_{\rm RG}$ has a common physical normalization for the selected spatial-volume states. Let $b$ be the fixed comparison-step integer on the conductance branch and set $b=1$ on the IMS-Feshbach branch. Write $K=k_*(a)$ and $\tau_{k_*(a)}=ba_K$ for the physical duration of the chosen comparison. The matching window satisfies
\begin{equation}
 0<c_\tau^-\leq\tau_{k_*(a)}\Lambda_{\rm RG}\leq c_\tau^+<\infty
 \tag{4.8}\label{eq:main:4:8}
\end{equation}
with constants independent of cutoff and volume. At the matching scale, at least one of the following complete model-dependent terminal branches holds with constants uniform in cutoff and volume.
\begin{enumerate}
\item The single-slice conductance branch, consisting of Hypotheses~\suppref{hypothesis.10.10}{S10.10} and \suppref{hypothesis.10.18}{S10.18}, with the compression bound (\suppref{equation.10.81}{S10.81}) and the following matching comparison. Put $K=k_*(a)$, $\tau=ba_K$, $D_\tau=(I-T_K^b)/\tau$, $\Pi_c=J_1J_1^*$ and $\Pi_e=I-\Pi_c$. Set $A=\lambda_{{\rm dec},K}$, $m=\widehat m_{\rm cond}\Lambda_{\rm RG}$ and $h_\tau(m)=(1-e^{-\tau m})/\tau$. If $\Pi_e\mathcal H_K\ne\{0\}$, require a bound $\langle w,D_\tau w\rangle\geq\gamma\|w\|^2$ on that space and put $c=\|\Pi_c T_K^b\Pi_e\|/\tau$, with
\begin{equation}
 A\geq h_\tau(m),\qquad \gamma\geq h_\tau(m),\qquad
 c^2\leq(A-h_\tau(m))(\gamma-h_\tau(m)).
\end{equation}
Require these inequalities uniformly in cutoff and spatial volume. If the complement vanishes, only $A\geq h_\tau(m)$ is needed. For a proper single-slice space the complementary estimate concerns the compression of $D_\tau$ to its orthogonal complement. A lower bound on the Hamiltonian form restricted to a nonreducing subspace alone gives no such estimate.
\item The IMS-Feshbach branch, consisting of Hypotheses~\suppref{hypothesis.10.23}{S10.23} and \suppref{hypothesis.10.27}{S10.27}, with constant $\widehat m_{\rm block}$ from \eqref{eq:main:4:6}.
\end{enumerate}
For the chosen terminal estimate define
\begin{equation}
 \widehat m_{\rm term} =
 \begin{cases}
  \widehat m_{\rm cond}, & \text{for the selected conductance branch},\\
  \widehat m_{\rm block},& \text{for the selected IMS-Feshbach branch}.
 \end{cases}
 \tag{4.9}\label{eq:main:4:9}
\end{equation}
Here $\widehat m_{\rm cond}=q_* /(A_*c_\tau^+)$ follows from the full-cell bounds and their comparison with the physical slice kernel in Hypothesis~\suppref{hypothesis.10.18}{S10.18}. The matching window, estimates on discarded states and all subsequent error bounds refer to the same $\widehat m_{\rm term}$.

The corresponding terminal energy and one-step form bound at $a_K=\tau_{k_*(a)}/b$ are
\begin{equation}
 \mu_K^{\rm cert}:=\widehat m_{\rm term}\Lambda_{\rm RG},
 \qquad
 g_K^{\rm cert}:=\frac{1-e^{-a_K\mu_K^{\rm cert}}}{a_K}.
 \tag{4.10}\label{eq:main:4:10}
\end{equation}
Let $I_e$ be the set of indices $k<K$ for which the exact pullback $J_k:\mathcal H_{k+1}\to\mathcal H_k$ has a nonzero orthogonal complement. If $I_e\ne\varnothing$, there is a cutoff-independent $\xi\in(0,1)$ such that
\begin{equation}
 (c_\tau^+/b)\widehat m_{\rm term}\leq1-\xi,
 \tag{4.11}\label{eq:main:4:11}
\end{equation}
and hence
\begin{equation}
 a_K\mu_K^{\rm cert}\leq1-\xi .
 \tag{4.12}\label{eq:main:4:12}
\end{equation}
This compatibility condition applies only when the earlier exact chain has a nonzero complement; it imposes no condition on the separate matching single-slice complement. The preceding reverse blocking chain consists of the exact Osterwalder-Schrader pullbacks $J_k:\mathcal H_{k+1}\to\mathcal H_k$ and $a_{k+1}=b_ka_k$ for $k=0,\ldots,K-1$, and it satisfies Hypotheses~\suppref{hypothesis.8.33}{S8.33} and \suppref{hypothesis.8.34}{S8.34}. Each such blocking step is governed by Theorem~\suppref{theorem.7.29}{S7.29} and Corollary~\suppref{corollary.7.30}{S7.30}. Define
\begin{equation}
 \widehat g_{\rm match}:=
 \min_{x\in[c_\tau^-/b,c_\tau^+/b]}
           \frac{1-e^{-\widehat m_{\rm term}x}}{x}>0 .
 \tag{4.13}\label{eq:main:4:13}
\end{equation}
The selected terminal branch and exact spectral mapping therefore certify the terminal one-step form bound in physical-time units. The reverse chain is initialized with $g_K:=g_K^{\rm cert}$, and
\begin{equation}
 g_K=g_K^{\rm cert}\geq g_{\rm term}:=\widehat g_{\rm match}\Lambda_{\rm RG}>0 .
 \tag{4.14}\label{eq:main:4:14}
\end{equation}
With $\beta_j^{\rm rev}$ and $r_k$ defined by (\suppref{equation.8.115}{S8.115}) and (\suppref{equation.8.120}{S8.120}), the exact weighted residual obeys
\begin{equation}
 \left(\prod_{k=0}^{K-1}r_k\right)\widehat g_{\rm match}
  -\sum_{j=0}^{K-1}\left(\frac{\beta_j^{\rm rev}}{\Lambda_{\rm RG}}
                        \prod_{k=0}^{j}r_k\right)
  \geq\widehat\rho_{\rm rev}>0 .
 \tag{4.15}\label{eq:main:4:15}
\end{equation}
Equation \eqref{eq:main:4:15} is precisely (\suppref{equation.8.122}{S8.122}) under the identifications
\begin{equation}
 g_{\rm term}=\widehat g_{\rm match}\Lambda_{\rm RG},\qquad
 \rho_{\rm rev}=\widehat\rho_{\rm rev}\Lambda_{\rm RG}.
 \tag{4.16}\label{eq:main:4:16}
\end{equation}
The uniformity of $\widehat\rho_{\rm rev}$ extends to the cutoff, spatial volume, blocking depth, boundary data, gauge-orbit stratum and large-field history.

Any vacuum-compatible comparison maps that remain after the reverse blocking chain, and only those maps, satisfy (\suppref{equation.10.125}{S10.125}) with auxiliary defects
\begin{equation}
\begin{aligned}
 0\leq\alpha_j^{\rm aux}(a,V)&\leq\tfrac12,&
       \beta_j^{\rm aux}(a,V)&\geq0,\\
 A_{\rm aux}(a,V)&:=\sum_j\alpha_j^{\rm aux}(a,V),&
 B_{\rm aux}(a,V)&:=\Lambda_{\rm RG}^{-1}\sum_j\beta_j^{\rm aux}(a,V).
\end{aligned}\tag{4.17}\label{eq:main:4:17}
\end{equation}
The auxiliary recurrence is $m_{j+1}\geq(1-\alpha_j^{\rm aux})m_j-\beta_j^{\rm aux}$, where $m_j$ bounds the Hamiltonian form and $\beta_j^{\rm aux}$ has units of energy. At the fine end of the reverse chain $a_0=a_{{\rm cut},N}$. Functional calculus and $1-e^{-x}\leq x$ give
\begin{equation}
 H_0\geq\frac{1}{a_{{\rm cut},N}}\left(I-e^{-a_{{\rm cut},N} H_0}\right)
 \tag{4.18}\label{eq:main:4:18}
\end{equation}
in quadratic-form order. Hence the reverse-chain conclusion
\begin{equation}
 g_0\geq\widehat\rho_{\rm rev}\Lambda_{\rm RG}
 \tag{4.19}\label{eq:main:4:19}
\end{equation}
gives the same lower bound on the Hamiltonian form on the vacuum complement. The auxiliary comparisons are required to leave a positive residual
\begin{equation}
 \rho_{\rm final}:=\inf_{a,V}
 \left[\widehat\rho_{\rm rev}\,e^{-2A_{\rm aux}(a,V)}
          -B_{\rm aux}(a,V)\right]>0 .
 \tag{4.20}\label{eq:main:4:20}
\end{equation}
In the absence of auxiliary comparisons, $A_{\rm aux}=B_{\rm aux}=0$ and $\rho_{\rm final}=\widehat\rho_{\rm rev}$. The auxiliary sums cover only maps applied in the forward direction after reverse blocking. All estimates refer to the full large-field sector of pure Wilson theory and are uniform in spatial volume.

\paragraph{Complementary states at earlier scales.}
At each exact step let $\Pi_{c,k}=J_kJ_k^*$ and $\Pi_{e,k}=I-\Pi_{c,k}$. Hypothesis~\suppref{hypothesis.8.33}{S8.33} requires a uniform constant $\gamma_{\rm elim}>0$ such that
\begin{equation}
 a_{k+1}^{-1}\langle w,(I-T_k^{b_k})w\rangle
   \geq\gamma_{\rm elim}\|w\|^2
 \qquad(w\in\Pi_{e,k}\mathcal H_k).
 \tag{4.21}\label{eq:main:4:21}
\end{equation}
For \eqref{eq:main:4:15}, set $\epsilon_k=\|J_k^*T_k^{b_k}J_k-T_{k+1}\|$, $\delta_k=\|\Pi_{c,k}T_k^{b_k}\Pi_{e,k}\|$, $\beta_k^{\rm rev}=\epsilon_k/a_{k+1}$, $A_k=g_{k+1}-\beta_k^{\rm rev}$ and $c_k=\delta_k/a_{k+1}$. Take $\gamma_k=\gamma_{\rm elim}$ on $I_e$ and $\gamma_k=g_{k+1}$ at an onto step for purposes of the scalar formula. The hypothesis requires $A_k>0$, $c_k^2<A_k\gamma_k$ and $\gamma_k\geq g_{k+1}$, and sets $r_k=1-c_k/\sqrt{A_k\gamma_k}$. On the exact pullbacks $\epsilon_k=\delta_k=0$ and $r_k=1$. One must still prove \eqref{eq:main:4:21} on every nonzero complementary space. The later auxiliary comparisons start from the Hamiltonian bound at the finest scale.

\subsection{Uniform coercivity of the Wilson cutoff Hamiltonian}
\resultheading{theorem.10.35}{Theorem}{Conditional ultraviolet-to-infrared physical mass generation}{S10.35}
\emph{Assume the exact all-scale construction of Theorem~\ref{res:main:theorem.8.38} and the tuned ultraviolet trajectory of Theorem~\ref{res:main:theorem.9.33}. Suppose Hypothesis~\ref{res:main:hypothesis.10.33} holds on this family, including the complementary estimates of Hypotheses~\suppref{hypothesis.8.33}{S8.33} and \suppref{hypothesis.8.34}{S8.34}. Then there exist $\bar a>0$ and $c_*=\rho_{\rm final}>0$, independent of the spatial volume and of the admissible cutoff $a=a_{{\rm cut},N}=L^{-N}a_{\rm phys}\in(0,\bar a]$, such that the finite-volume physical Hamiltonian form satisfies}
\begin{equation}
 \mathfrak t_{a,V}(F,F)\geq c_*\Lambda_{\rm RG}\|P_{a,V}^\perp F\|^2
 \tag{4.22}\label{eq:main:4:22}
\end{equation}
\emph{for every $F$ in its form domain, where $P_{a,V}^\perp$ projects onto the orthogonal complement of the stationary vacuum. Equivalently,}
\begin{equation}
 \|e^{-tH_{a,V}}P_{a,V}^\perp\|\leq e^{-c_*\Lambda_{\rm RG}t}
 \qquad(t\geq0).
 \tag{4.23}\label{eq:main:4:23}
\end{equation}
\emph{If, at fixed $a$, the finite-volume physical forms and vacuum projections converge in a vacuum-compatible Mosco sense to an infinite-volume form, then the same estimates hold for the infinite-volume Hamiltonian.}

\smallskip\noindent\emph{Proof.}
Choose a terminal estimate satisfying the matching and reverse-transfer hypotheses. If both estimates hold, one may use the larger value provided it too satisfies the upper bound in the matching window.
For the conductance branch, Corollary~\suppref{corollary.10.19}{S10.19} bounds the centered retained form by $A=\lambda_{{\rm dec},K}$. Here $A=q_* /(A_*\tau)$ and $m=\widehat m_{\rm cond}\Lambda_{\rm RG}=q_*\Lambda_{\rm RG}/(A_*c_\tau^+)$ use the bounded full-cell forms of Hypothesis~\suppref{hypothesis.10.18}{S10.18}. Since $\tau\Lambda_{\rm RG}\leq c_\tau^+$, one has $A\geq m>h_\tau(m)>0$. The complementary and cross estimates are imposed with this same $A$ and target $m$. Choose the comparison spectral lower bound $m'=-\tau^{-1}\log(1-\tau A)$, which is well defined since $0<\tau A<1$ by Corollary~\suppref{corollary.10.19}{S10.19}; its retained constant is exactly $A$. Apply Theorem~\suppref{theorem.7.29}{S7.29} once with $J=J_1$, comparison operator $P_b$, physical duration $\tau=ba_K$ and zero compression discrepancy. If its complement is nonzero, the lower-bound matrix has smaller eigenvalue
\begin{equation}
 \lambda_- = \frac{A+\gamma-\sqrt{(A-\gamma)^2+4c^2}}{2}.
\end{equation}
The three matching inequalities assert positive semidefiniteness of that matrix after subtracting $h_\tau(m)I$, hence $\lambda_-\geq h_\tau(m)$. For a zero complement the retained bound alone gives the same conclusion. Spectral calculus for $T_K^b=e^{-\tau H_K}$ therefore gives a rank-one vacuum and physical Hamiltonian gap at least $m=\widehat m_{\rm cond}\Lambda_{\rm RG}$. In particular, the pointwise condition $c^2<A\gamma$ alone would not supply this uniform target. On the IMS-Feshbach branch, Corollary~\suppref{corollary.10.29}{S10.29} supplies the bound \eqref{eq:main:4:6}. Thus the selected complete branch and \eqref{eq:main:4:9} give the matching-scale Hamiltonian lower bound
\begin{equation}
 m_K\geq\widehat m_{\rm term}\Lambda_{\rm RG}.
 \tag{4.24}\label{eq:main:4:24}
\end{equation}
Write $g_k$ for the one-step transfer-form lower bound at scale $k$, in physical energy units. The map $E\mapsto a_K^{-1}(1-e^{-a_KE})$ is increasing, so the resulting terminal one-step form gap is
\begin{equation}
 g_K:=\frac{1-\exp[-a_K\widehat m_{\rm term}\Lambda_{\rm RG}]}{a_K}
       \geq\widehat g_{\rm match}\Lambda_{\rm RG}.
 \tag{4.25}\label{eq:main:4:25}
\end{equation}
Indeed, with $x=a_K\Lambda_{\rm RG}\in[c_\tau^-/b,c_\tau^+/b]$, the ratio of the right-hand side before the inequality to $\Lambda_{\rm RG}$ is $(1-e^{-\widehat m_{\rm term}x})/x$. This function is continuous and strictly positive on the compact matching interval, so its minimum \eqref{eq:main:4:13} is positive.

Apply Lemma~\suppref{lemma.7.32}{S7.32} with $\mu_K=\mu_K^{\rm cert}$. If $I_e\ne\varnothing$, the matching condition and monotonicity of the spacings give the bounds
\begin{equation}
 \sup_{0\leq k<K}g_{k+1}\leq\mu_K^{\rm cert}
 \leq(1-\xi)a_K^{-1}<a_K^{-1}
 \leq\inf_{k\in I_e}a_{k+1}^{-1}.
 \tag{4.26}\label{eq:main:4:26}
\end{equation}
The last inequality is an equality when $K-1\in I_e$. For $I_e\ne\varnothing$ the complementary comparison itself requires $\sup_{k\in I_e}g_{k+1}\leq\gamma_{\rm elim}\leq\inf_{k\in I_e}a_{k+1}^{-1}$; see (\suppref{equation.8.119}{S8.119}). An onto step contributes no restriction to this interval. The stronger all-step bound in \eqref{eq:main:4:26} is sufficient for numerical compatibility on the selected chain. Establishing a uniform $\gamma_{\rm elim}$ in \eqref{eq:main:4:21} requires the separate transfer-form estimate. If $I_e=\varnothing$, no such complementary estimate is required.

Along the preceding exact chain, Proposition~\ref{res:main:proposition.7.25} applies at each step. Both defects vanish. An onto exact step transports the Hamiltonian by unitary equivalence; a step with a nonzero complement uses the minimum of the retained gap and the complementary lower bound. Hypotheses~\suppref{hypothesis.8.33}{S8.33} and \suppref{hypothesis.8.34}{S8.34} retain the required estimates on every such earlier complement, in the physical form $(I-T_k^{b_k})/a_{k+1}$. To propagate $\mu_K^{\rm cert}$, start with $g_K=h_{a_K}(\mu_K^{\rm cert})$. The exact spacing map gives $g_k=h_{a_k}(\mu_K^{\rm cert})$ on the retained sector. Since $\gamma_k\geq g_{k+1}$, the complementary sector has at least that same physical mass. The argument applies whether or not the vacuum is cyclic for the transfer operator and coarse time-zero multiplications. Applying Corollary~\suppref{corollary.7.30}{S7.30} with the assumed weighted residual \eqref{eq:main:4:15} yields
\begin{equation}
 g_0\geq\widehat\rho_{\rm rev}\Lambda_{\rm RG}>0 .
 \tag{4.27}\label{eq:main:4:27}
\end{equation}
For the nontrivial gauge group in this construction the physical vacuum complement is nonzero and the cutoff transfer operator is injective by Theorems~\suppref{theorem.3.22}{S3.22} and \suppref{theorem.3.12}{S3.12} on the physical gauge-invariant space. The exact nonlinear map in Corollary~\suppref{corollary.7.30}{S7.30} therefore gives $0<a_{{\rm cut},N}g_0<1$. Spectral mapping is consequently applicable and yields
\begin{equation}
 m_{\rm fine}\geq-\frac1{a_{{\rm cut},N}}\log(1-a_{{\rm cut},N}g_0)
       \geq g_0\geq\widehat\rho_{\rm rev}\Lambda_{\rm RG}.
 \tag{4.28}\label{eq:main:4:28}
\end{equation}

For the remaining auxiliary maps, Lemma~\suppref{lemma.10.30}{S10.30} iterates the recurrence in \eqref{eq:main:4:17}. Starting with \eqref{eq:main:4:28} and applying the uniform lower bound \eqref{eq:main:4:20} gives
\begin{equation}
 m_{\rm final}\geq\rho_{\rm final}\Lambda_{\rm RG}=c_*\Lambda_{\rm RG}
 \tag{4.29}\label{eq:main:4:29}
\end{equation}
for the final Hamiltonian-form constant, with $c_*=\widehat\rho_{\rm rev}$ when no auxiliary comparison is needed. This proves \eqref{eq:main:4:22}. Proposition~\suppref{proposition.10.2}{S10.2} gives \eqref{eq:main:4:23}.

For the last assertion, embed the finite-volume and infinite-volume Hilbert spaces in the common ambient space from Definition~\suppref{definition.10.31}{S10.31}. The estimate \eqref{eq:main:4:22} is uniform in the volume, and Lemma~\suppref{lemma.10.32}{S10.32} therefore gives the same lower bound for the infinite-volume form. Proposition~\suppref{proposition.10.2}{S10.2} then gives the infinite-volume semigroup estimate.\hfill$\square$

For centered physical vectors, \eqref{eq:main:4:23} bounds each matrix element by the product of their norms times $e^{-c_*\Lambda_{\rm RG}t}$. Its interpretation as a Euclidean correlation bound requires a stationary state whose translations are represented by this semigroup.

\section{Stationary cutoff states and continuum observables}

To read the cutoff energy bound of Theorem~\ref{res:main:theorem.10.35} in the Wilson measure, we need its stationary state and the insertions that represent physical time translations. We first send the temporal extent to infinity at fixed spacing and spatial volume. We then take the spatial thermodynamic limit at each spacing, and finally the continuum limit along the tuned trajectory. The required identifications are stated in Hypothesis~\suppref{hypothesis.11.24}{S11.24} of Appendix K.

\subsection{Selection of the state}

Let $a$ denote the lattice spacing, $\ell$ the spatial side length, $V=\ell^3$ its volume, and $N_t$ the number of temporal lattice intervals. At fixed $a$ and $\ell$, let $N_t$ tend to infinity through even integers in the periodic Wilson measure. Periodic temporal boundary conditions give a trace of powers of the transfer operator. Open temporal boundaries give the same limit for insertions whose distance from both boundaries tends to infinity, provided both boundary vectors have nonzero overlap with the ground state. The finite-volume physical transfer operator is positive, injective and trace class, with simple maximal eigenvalue $\lambda_{a,\ell}$. Write $\widehat T_{a,\ell}=T_{a,\ell}/\lambda_{a,\ell}$ and let $P_{a,\ell}$ project onto its vacuum. The remaining eigenvalues of $\widehat T_{a,\ell}$ lie in $[0,1)$ and are summable, so dominated convergence gives $\widehat T_{a,\ell}^{N_t}\to P_{a,\ell}$ in trace norm. For a continuous slice insertion spanning a fixed number $d$ of intervals, the trace representation gives
\begin{equation*}
 \frac{\operatorname{Tr}(\widehat T_{a,\ell}^{\,N_t-d}Y_{a,\ell})}
      {\operatorname{Tr}(\widehat T_{a,\ell}^{\,N_t})}
 \longrightarrow \langle\Omega_{a,\ell},Y_{a,\ell}\Omega_{a,\ell}\rangle .
\end{equation*}
Here $Y_{a,\ell}$ is the normalized insertion word, including the residual gauge projection. Its individual factors may act on the unreduced slice space. Gauge averaging and approximation by finite sums of such words extend the limit to bounded continuous local insertions. The argument requires trace-norm convergence only at fixed $a$ and $\ell$ (Lemma~\suppref{lemma.3.25}{S3.25} and Proposition~\ref{res:main:proposition.11.25}).

Denote this infinite-time state by $\mathbb E_{a,V}$. At fixed $a$, choose a spatial subsequence $\ell_j(a)\to\infty$ along which bounded local expectations converge to $\mathbb E_a$. For the continuum limit of the mass-generation theorem use the admissible spacings $a_n=a_{\mathrm{cut},N_n}\downarrow0$ with ultraviolet blocking depth $N_n\to\infty$. Here $N_n$ is a blocking depth and $N_t$ is the temporal extent in lattice units. Moment and reflection estimates used in the temporal limit must hold uniformly on the corresponding rectangular periodic lattices. Equating the resulting state with a simultaneous limit over cubic tori requires boundary independence.

\subsection{From the generated scale to stationary correlations}

Let $\mathcal C_{+,c}$ be a unital core of bounded continuous gauge-invariant cylinders with compact positive-time support, closed under the reflected shifts that have support in that half-space. For $F\in\mathcal C_{+,c}$ let $F_{a,V}$ be its evaluation and $F^\circ_{a,V}=F_{a,V}-\mathbb E_{a,V}[F_{a,V}]$. Use $\tau_t$ for time translation and $\Theta_{\rm cyl}$ for antilinear time reflection, so $(\Theta_{\rm cyl}F)(\Phi)=\overline{F(\theta\Phi)}$ with $\theta$ the reflection of the configuration. Hypothesis~\suppref{hypothesis.11.24}{S11.24} requires support-compatible evaluations, reflections and shifts, a bound $\|F_{a,V}\|_\infty\leq\|F\|_\infty$, and convergence of bounded local correlations in the selected spatial limit. For observables smoothed at positive resolution, this hypothesis includes preservation of positive-time support by the cutoff evaluation.

Write $H_{a,V}=-a^{-1}\log\widehat T_{a,\ell}$ for the transfer Hamiltonian of the selected state. Hypothesis~\suppref{hypothesis.11.24}{S11.24} identifies its closed form and vacuum projection with those of Theorem~\ref{res:main:theorem.10.35}. The constant cylinder represents the unit vacuum. Writing $[F_{a,V}]$ for the Osterwalder-Schrader (OS) class of an insertion, we require
\begin{equation*}
 \mathbb E_{a,V}\big[(\Theta_{\rm cyl}F_{a,V})\tau_tG_{a,V}\big]
     =\langle [F_{a,V}],e^{-tH_{a,V}}[G_{a,V}]\rangle ,
     \qquad t\in a\mathbb N_0 .
\end{equation*}
With this identity the semigroup bound of Theorem~\ref{res:main:theorem.10.35} applies to the reflected Wilson expectation on the left.

\resultheading{proposition.11.25}{Proposition}{Stationary clustering}{S11.25}
Under Theorem~\ref{res:main:theorem.10.35} and Hypothesis~\suppref{hypothesis.11.24}{S11.24}, decrease $\bar a$ if necessary and let $\underline\Lambda_{\rm RG}>0$ be the infimum of $\Lambda_{\rm RG}(a)$ on the admissible cutoffs $a\leq\bar a$. Set $m_{\rm cl}=c_*\underline\Lambda_{\rm RG}$. For every $F,G\in\mathcal C_{+,c}$ there is a finite $C_{F,G}$ such that
\begin{equation*}
 \left|\mathbb E_{a,V}\big[F^\circ_{a,V}\,\tau_tG^\circ_{a,V}\big]\right|
 \leq C_{F,G}e^{-m_{\rm cl}t} ,
 \qquad t\in a\mathbb N_0 .
\end{equation*}
The exponent is independent of the pair of cylinders. For a fixed pair its prefactor is uniform in the admissible cutoff, spatial volume and lattice time. The same inequality holds in the selected spatial limit.

To pass from the reflected product to the ordinary covariance, choose $L_F$ larger than the temporal support of $F$, including the margin required by its cutoff evaluation. Set $s_a=a\lceil L_F/a\rceil$ and $\sigma_F=L_F+\bar a$, so that $s_a\leq\sigma_F$ and $\widetilde F_{a,V}=\tau_{s_a}\Theta_{\rm cyl}F^\circ_{a,V}$ has positive-time support. For lattice times $t\geq s_a$, stationarity and reflection identify the ordinary centered covariance with
\begin{equation*}
 \big\langle[\widetilde F_{a,V}],e^{-(t-s_a)H_{a,V}}[G^\circ_{a,V}]\big\rangle .
\end{equation*}
Centering puts the second vector in the vacuum complement. The reflected norms of these two vectors are bounded by $2\|F\|_\infty$ and $2\|G\|_\infty$, uniformly in the shift. For $t\geq s_a$ the semigroup bound therefore gives $C_{F,G}=4\|F\|_\infty\|G\|_\infty e^{m_{\rm cl}\sigma_F}$. The ordinary sup-norm estimate gives the same bound for $0\leq t<s_a$. The spatial limit preserves the two-point function and both first moments. Unbounded insertions require uniform integrability of the centered, reflected and translated products.

A diagonal coefficient $\langle v,e^{-tH_a}v\rangle$ of the stationary thermodynamic Hamiltonian decreases with $t$. A bound $C_{a,v}e^{-m_*ka}$ at every lattice time $ka$, $k\geq0$, extends to all real $t\geq0$ by evaluating it at $a\lfloor t/a\rfloor$. The prefactor grows by at most $e^{m_*\bar a}$. This interpolation uses unbounded temporal extent at each fixed cutoff.

At a fixed continuum time $t$, take lattice translates $t_n\in a_n\mathbb N_0$ tending to $t$. If first moments and bounded two-point correlations, with these translates and reflections, converge on the selected subsequence, the same inequality holds in the limiting bounded state (Theorem~\suppref{theorem.11.26}{S11.26}). In a weakly convergent family of regularized laws, bounded continuous cylinders of smeared coordinates allow this passage when the evaluations converge uniformly on compact sets and tightness controls the complement. Application to the reconstructed local fields will also require density in their physical Hilbert space.

\subsection{Fixed physical resolution and local composite fields}

Hypothesis~\suppref{hypothesis.11.8}{S11.8} fixes a countable set $\mathcal J_{\rm reg}$ of gauge-invariant observables regularized at fixed positive physical resolution. For a component indexed by $\alpha$, its renormalized lattice field defines a random distribution by integrating a Schwartz test function over the cells $Q_a(x)=x+[0,a)^4$,
\begin{equation*}
 \Phi_a^\alpha(f)=
 \sum_{x\in a\mathbb Z^4} Z_a^\alpha O_a^\alpha(x)
                   \int_{Q_a(x)} f(y)\,dy .
\end{equation*}
For tensor-valued observables this formula uses the component pairing. The factors $Z_a^\alpha$ are fixed by physical normalization conditions. For each component, the hypothesis bounds a positive moment of the norm in a Hermite-Sobolev space compactly embedded in the space used for weak convergence of laws. Given $\epsilon>0$, Markov's inequality gives compact sets in the component spaces with escape probabilities at most $2^{-j}\epsilon$ for components $j\geq1$, uniformly in $a$. Their product is compact and has probability at least $1-\epsilon$. Theorem~\suppref{theorem.11.9}{S11.9} then supplies subsequential weak convergence of the joint laws to a Radon law.

Polynomial moments of the regularized fields can involve unbounded random variables.
Hypothesis~\suppref{hypothesis.11.12}{S11.12} supplies uniform integrability for polynomial moments of the regularized observables. Uniform bounds in Schwartz seminorms extend discrete translation invariance to all continuum translations. Rotation covariance uses the anisotropy estimate of Hypothesis~\suppref{hypothesis.11.20}{S11.20}. Reflection positivity passes to the limit for positive-time insertions with the required reflection and support properties. A smoothing kernel with temporal extent, for example, may couple an insertion to both sides of the reflection plane.

At fixed order, the moment bound for a tuple of regularized labels gives continuity of the corresponding multilinear form on Schwartz space. By the Schwartz kernel theorem the form has a tempered distribution kernel. Permuting the fields and their arguments preserves it, since the regularized coordinate random variables commute. The resulting bounds can depend on the order. The order-uniform growth required for local reconstruction is a separate estimate. For schemes with matched scale, coupling and observable normalizations, the vanishing difference of each renormalized correlation in Theorem~\suppref{theorem.11.39}{S11.39} identifies their limiting Schwinger distributions along a common convergent subsequence. Equality of the probability laws additionally requires moment determinacy for the regularized coordinates, or equality on a measure-determining class of bounded cylinders.

For the local theory the data are renormalized, unflowed composites and their derivative descendants. Hypothesis~\suppref{hypothesis.11.43}{S11.43} specifies mixing prescriptions and convergence on tests flat to every order on every coincidence diagonal. These tests cannot distinguish two extensions that differ by distributions supported on those diagonals. The same hypothesis requires a fixed renormalization prescription at coincident points and convergence of the prescribed local distributions on the full Schwartz space. Their contact terms must respect the curvature and gauge identities, distributional differentiation and stress-tensor normalization. Under the independent local hypotheses, Theorem~\suppref{theorem.11.44}{S11.44} identifies the matched Euclidean local field distributions and removes the listed auxiliary deformations. Theorem~\suppref{theorem.11.45}{S11.45} assembles this conclusion with compactness of the regularized laws. The local input includes a centered state of positive physical norm and a nonzero higher truncated correlation for separated insertions. The regularized probability and moment theorems concern their own generating observable algebra. Connecting the two algebras on the full physical sector calls for the matching in Hypothesis~\ref{res:main:hypothesis.13.29}.

\section{Spectral convergence and persistence of a common threshold}

The cutoff and limiting Hamiltonians act on different Hilbert spaces because even the null space of the reflected inner product can change with the spacing. Theorem~\ref{res:main:theorem.2.30} passes the cutoff bound to the limiting space by recovering the energy and the vacuum component of each vector in its form domain. Convergence of physical-time matrix elements on a common algebra provides one way to construct those recovery sequences.

\subsection{Recovery and the vacuum component}

\resultheading{definition.2.29}{Definition}{Vacuum-compatible recovery convergence}{S2.29}
Let $(\mathcal H_n,\mathfrak h_n,P_n)$ and $(\mathcal H,\mathfrak h,P)$ consist of Hilbert spaces, nonnegative closed quadratic forms, and orthogonal projections onto their respective zero-energy subspaces. In a Hilbert comparison system as in Definition~\suppref{definition.12.1}{S12.1}, the sequence has vacuum-compatible recovery convergence if, for every $u\in\operatorname{Dom}(\mathfrak h)$, there exist $u_n\in\operatorname{Dom}(\mathfrak h_n)$ such that, with strong convergence in the sense of Definition~\suppref{definition.12.2}{S12.2},
\begin{equation*}
 u_n\longrightarrow u,\qquad
 \mathfrak h_n[u_n,u_n]\longrightarrow\mathfrak h[u,u],\qquad
 P_nu_n\longrightarrow Pu. \tag{6.1}\label{eq:main:6:1}
\end{equation*}
An alternative sufficient realization uses isometric embeddings $\jmath_n:\mathcal H_n\to\mathcal K$ and $\jmath:\mathcal H\to\mathcal K$ into a common Hilbert space $\mathcal K$. In this realization, for every $u\in\operatorname{Dom}(\mathfrak h)$, require a sequence $u_n\in\operatorname{Dom}(\mathfrak h_n)$ satisfying
\begin{equation*}
 \jmath_nu_n\longrightarrow\jmath u,\qquad
 \mathfrak h_n[u_n,u_n]\longrightarrow\mathfrak h[u,u],\qquad
 \jmath_nP_nu_n\longrightarrow\jmath Pu. \tag{6.2}\label{eq:main:6:2}
\end{equation*}
Either realization suffices for the following argument.

In Definitions~\suppref{definition.12.1}{S12.1}-\suppref{definition.12.2}{S12.2}, $\Phi_n$ and $\Phi$ map a common vector space $\mathcal C$ to the cutoff and limiting Hilbert spaces, respectively, with dense limiting image and convergent inner products on $\mathcal C$. For intrinsic weak convergence one tests bounded sequences against each $\Phi_n F$, with $F$ fixed. For intrinsic strong convergence to $u$ there must be common representatives $F_j$ for which $\Phi F_j$ approximates $u$ in the limit space and
\begin{equation*}
 \lim_{j\to\infty}\limsup_{n\to\infty}
      \|u_n-\Phi_n F_j\|_{\mathcal H_n}=0 .
\end{equation*}
For each desired accuracy, one common representative $F_j$ thus suffices at all sufficiently fine cutoffs. A positive-time observable may have positive norm at every cutoff and zero norm in the limit. The triangle inequality and convergence of norms for fixed common representatives give convergence of the recovered norms.

In generalized Mosco convergence the recovery inequality bounds the $\limsup$ of cutoff energies by the continuum energy. The complementary inequality bounds the continuum energy by the $\liminf$ along every weakly convergent sequence. A strongly recovering sequence also converges weakly, so its energies converge exactly. For the gap passage, the recovery upper bound and the convergence of the projected norms already give the necessary inequality. A lower-semicontinuity statement alone would have the wrong direction for this purpose.

\resultheading{theorem.2.30}{Theorem}{Uniform coercivity passes to the continuum}{S2.30}
Assume vacuum-compatible recovery convergence in the sense of Definition~\ref{res:main:definition.2.29}. Suppose there exists $m_*>0$ such that
\begin{equation*}
 \mathfrak h_n[v,v]\geq m_*\|(I-P_n)v\|_{\mathcal H_n}^2
 \qquad(v\in\operatorname{Dom}(\mathfrak h_n)) \tag{6.3}\label{eq:main:6:3}
\end{equation*}
for every $n$. Then
\begin{equation*}
 \mathfrak h[u,u]\geq m_*\|(I-P)u\|_{\mathcal H}^2
 \qquad(u\in\operatorname{Dom}(\mathfrak h)). \tag{6.4}\label{eq:main:6:4}
\end{equation*}
If $\mathfrak h$ is the quadratic form of a nonnegative self-adjoint operator $H$ and $P=E_H(\{0\})$, then $\operatorname{spec}(H)\subset\{0\}\cup[m_*,\infty)$.

\emph{Proof.} Fix $u\in\operatorname{Dom}(\mathfrak h)$ and choose its recovery sequence. Intrinsic strong convergence gives convergence of the norms of both $u_n$ and $P_nu_n$ (Proposition~\suppref{proposition.12.5}{S12.5}). In the ambient realization, isometry gives the same conclusion. Orthogonality of the projections gives
\begin{align*}
 \|(I-P_n)u_n\|^2 &= \|u_n\|^2-\|P_nu_n\|^2\\
 &\longrightarrow \|u\|^2-\|Pu\|^2=\|(I-P)u\|^2 .
\end{align*}
Apply \eqref{eq:main:6:3} to $u_n$ and pass to the limit in its energy and in its projected norm. This proves \eqref{eq:main:6:4}. For any $0<r<m_*$, a unit vector in $E_H((0,r])\mathcal H$ would be orthogonal to $P\mathcal H$ and have form energy at most $r$, contradicting \eqref{eq:main:6:4}. Spectral projections increase to $E_H((0,m_*))$ as $r$ increases to $m_*$. Thus the full open interval has zero spectral projection. $\square$

Only vectors in the limiting form domain have to be recovered. The cutoff Hamiltonians may have discrete finite-volume eigenvalues while the limiting positive spectrum has a continuous component. The existence of a nonzero vector orthogonal to the limiting vacuum will follow from the local nontriviality assumption.

\subsection{Physical-time data on the common algebra}

For the same selected stationary cutoff states, spatial limits and continuum subsequence as above, Hypothesis~\suppref{hypothesis.12.37}{S12.37} requires a common unital complex algebra $\mathcal D_+$ of bounded gauge-invariant positive-time cylinders. The cutoff and limit reflected forms are positive semidefinite. Writing $\omega_a$ and $\omega$ for the selected states, these are $q_a(F,G)=\omega_a((\Theta_{\rm cyl}F)G)$ and $q(F,G)=\omega((\Theta_{\rm cyl}F)G)$. The Hilbert quotients are separable, and the images of the algebra must be norm dense in the full intended physical spaces. For all $F,G\in\mathcal D_+$ and each fixed physical time $t\geq0$, require
\begin{align*}
 q_a(F,G)&\longrightarrow q(F,G),\tag{6.5}\label{eq:main:6:5}\\
 \langle[F]_a,S_a(t)[G]_a\rangle_{\mathcal H_a}
     &\longrightarrow\langle[F],S(t)[G]\rangle_{\mathcal H}.\tag{6.6}\label{eq:main:6:6}
\end{align*}
Here $S_a(t)=e^{-tH_a}$ and $S(t)=e^{-tH}$ are the strongly continuous self-adjoint contraction semigroups of the stationary physical Hamiltonians. The constant $1$ has unit norm and represents the invariant vacuum in every realization.

Set $q_n=q_{a_n}$ and $S_n(t)=S_{a_n}(t)$ on the selected sequence. The reflected pairings at $t=0$ determine the comparison of Hilbert spaces. Pairings at positive physical time determine convergence of the Hamiltonian forms. For the OS construction see refs.~\cite{r8,r9}, and for the comparison see Theorems~\suppref{theorem.12.34}{S12.34} and~\suppref{theorem.12.35}{S12.35} in Appendix L.

\resultheading{theorem.12.34}{Theorem}{Comparison system from convergent OS forms}{S12.34}
Let $\mathcal D_+$ be a complex vector space and let $q_n$ and $q$ be positive semidefinite sesquilinear forms on $\mathcal D_+$. Assume
\begin{equation}
 q_n(F,G)\longrightarrow q(F,G)\qquad (F,G\in\mathcal D_+).
\end{equation}
Let $\mathcal H_n$ and $\mathcal H$ be the Hilbert completions of $\mathcal D_+/\mathcal N_n$ and $\mathcal D_+/\mathcal N$, where
\begin{equation}
 \mathcal N_n=\{F:q_n(F,F)=0\},\qquad \mathcal N=\{F:q(F,F)=0\}.
\end{equation}
Assume that all these Hilbert completions are separable. Then the maps $\Phi_n F=[F]_n$ and $\Phi F=[F]$ define a Hilbert comparison system.

\emph{Proof.} The quotient images are dense in the corresponding completions. Their inner products satisfy
\begin{equation}
 \langle\Phi_n F,\Phi_n G\rangle_{\mathcal H_n}=q_n(F,G),\qquad
 \langle\Phi F,\Phi G\rangle_{\mathcal H}=q(F,G).
\end{equation}
Thus convergence of the reflected forms is exactly the convergence condition in Definition~\suppref{definition.12.1}{S12.1}. The null spaces may vary with $n$. If $F\in\mathcal N$, then $\|[F]_n\|^2=q_n(F,F)\to0$, as required. \(\square\)

\resultheading{theorem.12.35}{Theorem}{Mosco convergence from physical-time matrix elements}{S12.35}
In the setting of Theorem~\ref{res:main:theorem.12.34}, let $S_n(t)=e^{-tH_n}$ and $S(t)=e^{-tH}$ be self-adjoint contraction semigroups. Assume that, for every $F,G\in\mathcal D_+$ and every $t\geq0$,
\begin{equation}
 \langle\Phi_nF,S_n(t)\Phi_nG\rangle_{\mathcal H_n}
 \longrightarrow\langle\Phi F,S(t)\Phi G\rangle_{\mathcal H}. \tag{6.7}\label{eq:main:6:7}
\end{equation}
Then $S_n(t)$ converges strongly to $S(t)$ on every strongly convergent sequence for each $t>0$. Consequently, the forms of $H_n$ converge to the form of $H$ in the generalized Mosco sense.

\emph{Proof.} Fix $G\in\mathcal D_+$ and $t>0$. Equation \eqref{eq:main:6:7} and contractivity show that $S_n(t)\Phi_nG$ converges weakly to $S(t)\Phi G$. Self-adjointness and the semigroup law give
\begin{align*}
 \|S_n(t)\Phi_nG\|^2
   &=\langle\Phi_nG,S_n(2t)\Phi_nG\rangle\\
   &\longrightarrow\langle\Phi G,S(2t)\Phi G\rangle=\|S(t)\Phi G\|^2 .
   \tag{6.8}\label{eq:main:6:8}
\end{align*}
Proposition~\suppref{proposition.12.5}{S12.5} therefore gives strong convergence on the core. Let $u_n\to u$ strongly. Choose $G_j\in\mathcal D_+$ such that $\Phi G_j\to u$ and
\begin{equation}
 \lim_{j\to\infty}\limsup_{n\to\infty}\|u_n-\Phi_nG_j\|=0 .
\end{equation}
Since the semigroups are contractions,
\begin{align*}
 \|S_n(t)u_n-S_n(t)\Phi_nG_j\|&\leq\|u_n-\Phi_nG_j\|,\\
 \|S(t)u-S(t)\Phi G_j\|&\leq\|u-\Phi G_j\|.
\end{align*}
Strong convergence on the core, followed by $j\to\infty$, proves convergence on arbitrary strongly convergent vectors. Theorem~\suppref{theorem.12.18}{S12.18} then gives generalized Mosco convergence. \(\square\)

\paragraph{From the semigroup to the closed form.}
For densely defined nonnegative closed forms, Kuwae and Shioya's equivalence theorem~\cite[Theorem~2.4]{r21} identifies generalized Mosco convergence with strong resolvent convergence and with strong convergence of $S_n(t)f_n$ to $S(t)f$ for every $t>0$ and every strongly convergent $f_n\to f$ (Theorem~\suppref{theorem.12.18}{S12.18}). The convergence is relative to the comparison maps and core scalar products used in the preceding proof. In the form-to-semigroup direction, strong resolvent convergence gives convergence of the continuous functional calculus for $b(x)=e^{-tx}$. In the other direction one has the Laplace representation of $G_{n,\alpha}=(H_n+\alpha)^{-1}$ for $\alpha>0$. Pair this integral against a strongly convergent test sequence. The integrand converges at each positive time and is bounded by a constant times $e^{-\alpha t}$. For the squared norm, the semigroup law expresses the double integral in terms of the matrix element at time $t+s$ with integrable weight $e^{-\alpha(t+s)}$. Dominated convergence gives convergence of the pairings and norms. This yields strong resolvent convergence in the same comparison system.

The resolvent also shows explicitly how to recover a finite-energy vector. Write $\mathcal E_n$ and $\mathcal E$ for the Hamiltonian forms, $G_\alpha=(H+\alpha)^{-1}$, and choose $z_n\to u$ strongly for $u\in\operatorname{Dom}(\mathcal E)$. For $\alpha>0$ set
\begin{equation}
 u^{(\alpha)}=\alpha G_\alpha u,\qquad
 u_n^{(\alpha)}=\alpha G_{n,\alpha}z_n .
\end{equation}
Strong resolvent convergence gives $u_n^{(\alpha)}\to u^{(\alpha)}$ for each fixed $\alpha$. Since $H_nu_n^{(\alpha)}=\alpha(z_n-u_n^{(\alpha)})$, their cutoff energies satisfy
\begin{equation}
 \mathcal E_n(u_n^{(\alpha)})
 =\alpha\,\operatorname{Re}\langle z_n,u_n^{(\alpha)}\rangle
      -\alpha\|u_n^{(\alpha)}\|^2
 \longrightarrow \mathcal E(u^{(\alpha)}) .
\end{equation}
By the spectral theorem the multiplier $\alpha/(x+\alpha)$ tends to one and is bounded by one for $x\geq0$. Since the spectral measure of $u$ has finite first moment, $u^{(\alpha)}$ converges to $u$ in norm and its energy tends to $\mathcal E(u)$ as $\alpha\to\infty$. A diagonal choice therefore recovers both the vector and its energy. The diagonal sequence allows the chosen core approximants to vary with the cutoff.

The second part of Mosco convergence concerns a weakly convergent sequence $v_n\rightharpoonup v$. Its norms are bounded by some $M$. When the lower limit of its energies is finite, take a subsequence realizing that lower limit $L$. For fixed $\alpha>0$, the shifted form has the dual representation
\begin{equation}
 \mathcal E(v)+\alpha\|v\|^2
  = \sup_{f\in\mathcal H}
      \{2\,\operatorname{Re}\langle f,v\rangle-\langle f,G_\alpha f\rangle\}.
\end{equation}
The formula has value $+\infty$ outside the form domain. For each $f$ take $f_n\to f$ strongly and use the cutoff dual inequality with $f_n,v_n$. The linear term converges by weak-strong pairing and the quadratic resolvent term by strong resolvent convergence. Taking the supremum over $f$ gives $\mathcal E(v)+\alpha\|v\|^2\leq L+\alpha M^2$. Sending $\alpha$ down to zero proves the weak lower bound and completes the two form comparisons (Theorem~\suppref{theorem.12.15}{S12.15}).

The constant element $1$ represents normalized invariant vectors in the application. Strong convergence of $\Omega_n$ follows from the definition of strong convergence with the constant core approximant $1$. If $u_n$ converges weakly, the vacuum scalar coefficients converge because weak convergence may be tested at $1$. If $u_n\to u$ strongly, the coefficients in $P_nu_n=\Omega_n\langle\Omega_n,u_n\rangle$ converge and $\Omega_n\to\Omega$ strongly, so $P_nu_n\to Pu$ for the rank-one projections onto the constants. Subtracting yields strong convergence of the orthogonal components and convergence of their norms. Applied to the recovered vectors, this gives exactly the control used when passing the lower bound. The remaining Wilson input is a positive exponent in physical time, common to a dense family of cutoff states.

\resultheading{hypothesis.12.38}{Hypothesis}{Cutoff-uniform dense-core decay}{S12.38}
In each cutoff theory require $P_a=E_{H_a}(\{0\})=|\Omega_a\rangle\langle\Omega_a|$ and a norm-dense gauge-invariant subspace $\mathcal D_a$ of $(I-P_a)\mathcal H_a$. There must be a single $m_*>0$, independent of lattice spacing, spatial volume and renormalization depth, such that each $v\in\mathcal D_a$ admits a finite $C_{a,v}\geq0$ with
\begin{equation*}
 \langle v,e^{-tH_a}v\rangle\leq C_{a,v}e^{-m_*t},\qquad t\geq0 .\tag{6.9}\label{eq:main:6:9}
\end{equation*}
For any $r$ with $0<r<m_*$, positivity of the spectral measure bounds the left side below by $e^{-rt}\|E_{H_a}((0,r])v\|^2$. Multiplication by $e^{rt}$ and passage to $t\to\infty$ show that this projection annihilates $v$. By norm density it vanishes on the entire vacuum complement. The spectral theorem then gives \eqref{eq:main:6:3} with the same $m_*$, irrespective of the vector-dependent prefactors. Application of the stationary clustering estimate to obtain \eqref{eq:main:6:9} requires the centered insertion vectors to be dense \emph{after} the reflected quotient, and their time translates to represent the physical semigroup. A family of probes whose span misses a low-energy spectral subspace cannot yield this conclusion.

\resultheading{theorem.12.39}{Theorem}{Conditional spectral conclusion}{S12.39}
Under Hypotheses~\suppref{hypothesis.12.37}{S12.37} and \ref{res:main:hypothesis.12.38} each vector in the limiting form domain admits a Mosco recovery sequence whose components along the normalized constants converge strongly. Applying the proof of Theorem~\ref{res:main:theorem.2.30} to those components gives a continuum form lower bound on the orthogonal complement of the constant. Invariance gives $H\Omega=0$. The lower bound forces each zero-energy vector to lie in $\mathbb C\Omega$. Thus
\begin{equation*}
 \ker H=\mathbb C\Omega,\qquad
 \operatorname{spec}(H)\subset\{0\}\cup[m_*,\infty),\qquad
 \|e^{-tH}(I-|\Omega\rangle\langle\Omega|)\|\leq e^{-m_*t}.
\end{equation*}
For $0<r<m_*$ the spectral projection $E_{H_n}([0,r])$ is the cutoff vacuum projection, and $E_H([0,r])$ is its limiting counterpart. Thus their actions converge strongly on every strongly convergent sequence. The threshold may be the edge of continuous spectrum. To follow individual eigenvalues, one sufficient condition is compactness of the bounded-energy sets along every cutoff subsequence, as shown in the \suppref{detail.continuum.projections}{argument on spectral projections and compactness in Appendix L}.

\section{Local reconstruction and the continuum mass gap}
\label{sec:local-reconstruction}

Write $\mathcal H_b$, $H_b$ and $\Omega_b$ for the Hilbert space, Hamiltonian and vacuum obtained from the limiting bounded observables. A spectral estimate on $H_b$ applies to the local fields once their reconstructed generator is identified with $H_b$. The local Euclidean distributions include a separate prescription at coincident points. Already at order two, Euclidean extensions with the same restriction to coincidence-flat tests can differ by a distribution supported on the diagonal. Definition~\suppref{definition.13.4}{S13.4} and Theorem~\suppref{theorem.13.7}{S13.7} in Appendix M describe the physical space determined by that restriction.

\subsection{The local Schwinger functional}
Let $S$ be the normalized functional on the polynomial Borchers-Uhlmann algebra of the chosen finite family of local fields. Denote its positive-time algebra by $\mathfrak B_+$ and its antilinear time reflection by $\Theta_{\rm BU}$. The positive semidefinite form $S((\Theta_{\rm BU}F)G)$ defines the inner product on the quotient of $\mathfrak B_+$ by its null space. Write $\mathcal H_{\rm ext}$ for this completion, with vacuum represented by $1$. To construct the physical local-field space, first restrict to the span of $1$ and compactly supported tensors of test functions whose time supports are strictly ordered in the positive half-space. On these tensors the reflected inner product samples only mutually distinct insertion points. Its completion embeds isometrically in $\mathcal H_{\rm ext}$. Under Definition~\suppref{definition.13.6}{S13.6}, reconstruction identifies the ordered-time completion with the cyclic Wightman Hilbert space, denoted $\mathcal H_{\rm loc}$, and $[1]$ with its vacuum $\Omega_{\rm loc}$.

Each component $S_n$ is a tempered distribution. The functional is bosonically symmetric, Euclidean covariant and reflection positive on its specified domain. The renormalization prescription imposes permutation symmetry on the full extension, including its contact terms. Its restriction to noncoincident insertions supplies the symmetry used in Wightman reconstruction. The regularity condition is uniform in the order of the correlation function. There are constants $A,B\geq1$ and a continuous Hilbertian seminorm $p$ on the one-field test space such that
\begin{equation*}
 |S_n(f_1,\ldots,f_n)|\leq A B^n n!\prod_{j=1}^{n}p(f_j)
 \qquad(n\geq1).
 \tag{7.1}\label{eq:main:7:1}
\end{equation*}
For polynomials $F,G$ with bounded supports, translation of one support to infinity in a fixed Euclidean direction separating the supports gives $S(F\,\tau_aG)\longrightarrow S(F)S(G)$. Both this clustering property and the seminorm estimate are assumed for the specified extension. Their restrictions give the hypotheses of Theorem~\suppref{theorem.13.7}{S13.7}. Under these hypotheses the reconstructed joint translation spectrum lies in the closed forward light cone. The Euclidean functions obtained by analytic continuation of the Wightman distributions agree with $S_n$ on $\mathcal S_n^{\circ}$, the tests flat on all coincidence diagonals \cite{r8,r9}. Any distribution supported on these diagonals vanishes on that test space.

\resultheading{hypothesis.13.29}{Hypothesis}{Local reconstruction and matching of physical time}{S13.29}
Let $S_{\rm loc}^{\circ}$ denote the local gauge-invariant Schwinger family on the coincidence-flat spaces $\mathcal S_n^{\circ}$ of Hypothesis~\suppref{hypothesis.11.43}{S11.43}. Write $S_{\rm loc}$ for its prescribed extension to all Schwartz tests. This extension must define a normalized continuous functional on the observable Borchers-Uhlmann algebra satisfying Definition~\suppref{definition.13.6}{S13.6}, including its order-uniform regularity, reflection positivity and locality conditions. The finite set $\mathcal I$ indexes the complexified local fields with their prescribed tensor conjugations. Use the same stationary cutoff states, spatial and continuum subsequences and physical-time normalization as for the bounded observables. For the full Euclidean functional $S_{\rm YM}$ and reflection $\Theta_{\rm loc}=\Theta_{\rm BU}$, require on every finite polynomial $A$ in the Borchers-Uhlmann algebra
\begin{align*}
 S_{\rm YM}(A)&=S_{\rm loc}(A),\tag{7.2}\label{eq:main:7:2}\\
 S_{\rm YM}(\Theta_{\rm BU}A)&=S_{\rm loc}(\Theta_{\rm loc} A).\tag{7.3}\label{eq:main:7:3}
\end{align*}
Equations~\eqref{eq:main:7:2} and~\eqref{eq:main:7:3} impose equality on the full test spaces, including the contact terms. Analytic continuation recovers the common restriction to $\mathcal S_n^{\circ}$. The extension and its contact terms must satisfy the prescribed symmetry, covariance, reflection, Ward, Bianchi, mixing and derivative identities. These are conditions on local distributions, independent of moment bounds for the regularized coordinates $\mathcal J_{\rm reg}$. The extended functional must arise as the cutoff limit of renormalized local gauge-invariant Wilson observables on $\mathbb R^4$, give a nonzero centered vector in the physical ordered-time completion $\mathcal H_{\rm loc}$, and satisfy the operator-product, stress-energy, ultraviolet-normalization and regulator-removal conditions for the chosen compact simple gauge group. For the application with Hypothesis~\suppref{hypothesis.12.37}{S12.37}, assume a unitary $W_{\rm loc}\colon\mathcal H_b\to\mathcal H_{\rm loc}$ onto the cyclic Wightman space of the full intended family of local fields, satisfying $W_{\rm loc}\Omega_b=\Omega_{\rm loc}$ and
\begin{equation*}
 W_{\rm loc}e^{-tH_b}=e^{-tH_{\rm loc}}W_{\rm loc}\qquad(t\geq0).
 \tag{7.4}\label{eq:main:7:4}
\end{equation*}
Both spaces in \eqref{eq:main:7:4} must use the same stationary states, continuum subsequence and physical-time translations. If $\mathcal H_{\rm ext}$ is used to represent $\mathcal H_{\rm loc}$ through their common ordered-time vectors, the isometric image of those vectors must be dense in $\mathcal H_{\rm ext}$. Alternatively, one may exhibit an independent identification with the cyclic Wightman completion that implements the specified observables, fixes the vacuum and intertwines time translations. In either realization the centered local insertion must have positive norm in $\mathcal H_{\rm loc}$. If additional field labels are needed to generate the full sector, their reconstruction and identification are also required.

\subsection{Identifying the generator}
A centered local insertion of positive reflected norm in the physical reconstruction produces a vector orthogonal to the vacuum. A nonzero higher truncated correlation at disjoint supports excludes generalized-free behavior for the chosen family of fields. Both witnesses must hold for that family (Hypothesis~\suppref{hypothesis.11.43}{S11.43}). To identify it with pure Yang-Mills theory one must also verify the curvature and gauge identities, the prescribed short-distance normalization, and the action of translations generated by the normalized stress tensor. Theorem~\suppref{theorem.11.44}{S11.44} gives independence of the listed regulators for these renormalized distributions under its insertion estimates. Its role in the joint regularized and local limits is specified in Theorem~\suppref{theorem.11.45}{S11.45}.

Reconstruction applies to the restrictions $S_n|_{\mathcal S_n^{\circ}}$. It gives a positive-energy Poincar\'e representation with cyclic vacuum, local field-polynomial operators on a common invariant domain, and a nonnegative self-adjoint generator $H_{\rm loc}$. On the ordered positive-time core, equation~(\suppref{equation.13.95}{S13.95}) identifies Euclidean translation of a representative with physical semigroup action on its class. Density and contractivity extend that action to $\mathcal H_{\rm loc}$. Its use on other positive-time representatives presupposes the stated physical-space and translation identifications. Local commutativity concerns the field operators on that domain. A bounded local net also requires the essential self-adjointness, strong commutation and cyclicity assumptions of Definition~\suppref{definition.2.13}{S2.13}.

Equation~\eqref{eq:main:7:4} identifies the generators, including their domains. For $u\in\operatorname{Dom}(H_b)$, apply $W_{\rm loc}$ to the difference quotient of $e^{-tH_b}u$ at zero. The strong limit gives $H_{\rm loc}W_{\rm loc}u=W_{\rm loc}H_bu$. Applying $W_{\rm loc}^*$ proves the reverse domain inclusion. Functional calculus then transports the closed forms, and $W_{\rm loc}\Omega_b=\Omega_{\rm loc}$ transports the vacuum projection. The lower bound applies on the full local vacuum complement.

\resultheading{theorem.13.36}{Theorem}{Conditional Yang-Mills construction}{S13.36}
\emph{Assume Hypotheses~\ref{res:main:hypothesis.13.29}, \suppref{hypothesis.12.37}{S12.37}, and \ref{res:main:hypothesis.12.38}, including the specified local extension, generation of the full physical Wightman sector, and an onto unitary intertwining its vacuum and physical-time semigroup with those of the bounded-observable limit. Then there exists a nontrivial relativistic quantum field theory of local gauge-invariant observables on $\mathbb R^{1,3}$, identified by the conditions in Hypothesis~\ref{res:main:hypothesis.13.29} as pure quantum Yang-Mills theory for the chosen compact simple gauge group, with a cyclic vacuum spanning the Poincar\'e-invariant subspace and a positive-energy representation whose Hamiltonian $H=H_{\rm loc}$ satisfies}
\begin{equation*}
 \operatorname{spec}(H)\subset\{0\}\cup[m_*,\infty).
 \tag{7.5}\label{eq:main:7:5}
\end{equation*}

\noindent\emph{Proof.} By Theorem~\suppref{theorem.13.30}{S13.30}, reconstruction on the ordered-time core gives a positive-energy Wightman theory with local operators on a common invariant domain and a cyclic vacuum. The prescribed Euclidean extension separately carries the contact terms in the Ward and mixing identities. Hypothesis~\ref{res:main:hypothesis.13.29} gives its nontriviality, observable content and Yang-Mills identification. Theorem~\ref{res:main:theorem.12.39} gives a one-dimensional kernel and the lower bound $m_*$ on the vacuum complement of $H_b$. Conjugating the generators and vacuum projections by $W_{\rm loc}$, as in Theorem~\suppref{theorem.13.31}{S13.31}, gives the corresponding uniqueness statement and \eqref{eq:main:7:5} for $H_{\rm loc}$.\hfill$\square$

The number $m_*$ is the common cutoff decay rate of Hypothesis~\ref{res:main:hypothesis.12.38}. If Proposition~\ref{res:main:proposition.11.25} supplies this decay on a dense centered core for the same stationary family, one may take its calibrated rate. Every physical matrix coefficient between centered vectors then obeys the same exponential estimate, with their norm product as prefactor (Theorem~\suppref{theorem.13.32}{S13.32}). The spectral edge may exceed $m_*$ and may belong to continuous spectrum.

Proposition~\suppref{proposition.13.35}{S13.35} also gives a direct criterion using continuum clustering. It assumes convergence to a bounded stationary state with a common clustering rate, identification of reflected bounded matrix elements with the physical-time local semigroup, and density of the centered compact positive-time core in the full local vacuum complement. These assumptions imply the local gap at the continuum clustering rate. The assertion of form convergence in Theorem~\suppref{theorem.13.31}{S13.31} uses Hypotheses~\suppref{hypothesis.12.37}{S12.37} and~\ref{res:main:hypothesis.12.38}.

Indeed, take a centered compact positive-time cylinder $F$ and choose $s$ so that $\widetilde F=\tau_s\Theta_{\rm cyl}F$ belongs to the positive-time algebra. Stationarity and the assumed identity for local matrix elements express $\langle W_{\rm loc}[F],e^{-tH_{\rm loc}}W_{\rm loc}[F]\rangle$ as the bounded connected correlation of $\widetilde F$ and $\tau_{t+s}F$. The fixed shift changes only the prefactor. The common exponential bound excludes spectral weight below its stated threshold for each such vector. Density in $\Omega_{\rm loc}^{\perp}$ and invariance of $\Omega_{\rm loc}$ give the assertion for the full physical space. This argument uses a clustering estimate for the limiting state itself. Cutoff-dependent prefactors in \eqref{eq:main:6:9} may diverge in the continuum limit.

\subsection{Local nontriviality and an interaction witness}

The local identification hypothesis tests both the physical Hilbert space and the correlation functions of the chosen fields. For a symmetric polynomial $A$ localized in a bounded region and preserving a common invariant domain containing $\Omega$, a nonzero centered state is equivalent to
\begin{equation*}
 \|(A-\langle\Omega,A\Omega\rangle)\Omega\|^2
   =\langle\Omega,A^2\Omega\rangle-\langle\Omega,A\Omega\rangle^2>0 .
 \tag{7.6}\label{eq:main:7:6}
\end{equation*}
On the Euclidean side this is a reflected norm in the ordered-time reconstruction. It guarantees that the physical vacuum complement is nonempty.

For the local Schwinger family define the truncated functions by the partition identity
\begin{equation*}
 S_n(f_1,\ldots,f_n)=\sum_{\pi\in\Pi_n}\prod_{D\in\pi}
      S^T_{|D|}\big((f_j)_{j\in D}\big),
 \tag{7.7}\label{eq:main:7:7}
\end{equation*}
where $\Pi_n$ is the set of partitions of $\{1,\dots,n\}$. Hypothesis~\suppref{hypothesis.11.43}{S11.43} requires that for some order $n\geq3$ there exist local labels and test functions of mutually disjoint support for which
\begin{equation*}
 S_n^T(f_1,\ldots,f_n)\ne0 .
 \tag{7.8}\label{eq:main:7:8}
\end{equation*}
Separation removes contact terms from this test. It excludes generalized-free correlations for the specified fields \cite{r10,r23}. Identification with Yang-Mills theory also uses their gauge identities and short-distance normalization. The \suppref{detail.continuum.witnesses}{analysis of the two witnesses in Appendix M} gives a free-field example and states the corresponding moment and positivity conditions at fixed physical resolution.

\subsection{Spectral consequences for local probes}
Let $u$ be a vector in the reconstructed Hilbert space, $E_H$ the spectral resolution of its Hamiltonian and $\mu_u(B)=\langle u,E_H(B)u\rangle$ for a Borel set $B$. A diagonal Euclidean two-point function has the representation
\begin{align*}
 C_u(t)&=\langle u,e^{-tH}u\rangle,\qquad t\geq0,\tag{7.9}\label{eq:main:7:9}\\
 C_u(t)&=\int_{[0,\infty)}e^{-t\lambda}\,d\mu_u(\lambda).\tag{7.10}\label{eq:main:7:10}
\end{align*}
The total weight is $\|u\|^2$. For $t>0$ and every integer $k\geq0$, multiplication of the integrand by $\lambda^k$ gives a factor $\lambda^k e^{-t\lambda}$ bounded uniformly in $\lambda\geq0$ for $t$ in compact subintervals of $(0,\infty)$. Differentiation under the integral thus gives $(-1)^k C_u^{(k)}(t)\geq0$. A local probe can see only the energies carrying weight in its own measure. If $E_H(I)u=0$ on a low-energy interval $I$, the correlator of $u$ cannot detect states in $E_H(I)\mathcal H$. Different probes can therefore have different decay exponents.

For the complete physical Hamiltonian the hypothesis of Theorem~\suppref{theorem.13.32}{S13.32} excludes spectral measure in $(0,m_*)$ for every vector. Centering removes the atom at zero. In particular, take a gauge-invariant local field polynomial $A$ defined on the common invariant domain containing $\Omega$, or a bounded local observable when the bounded net is available. Corollary~\suppref{corollary.13.33}{S13.33} bounds the integrated diagonal response by
\begin{align*}
 \psi_A&=(A-\langle\Omega,A\Omega\rangle)\Omega,\tag{7.11}\label{eq:main:7:11}\\
 \int_0^\infty\langle\psi_A,e^{-tH}\psi_A\rangle\,dt
    &\leq m_*^{-1}\|\psi_A\|^2 .\tag{7.12}\label{eq:main:7:12}
\end{align*}
By Tonelli's theorem the time integral equals the integral of $1/\lambda$ against $\mu_{\psi_A}$ over $[m_*,\infty)$, which gives the stated bound. The converse susceptibility criterion in Theorem~\suppref{theorem.13.13}{S13.13} requires the inequality on the whole zero-energy complement with one common constant. To see the scope of this requirement, a nonzero vector in a spectral subspace with energies at most $r<m_*$ and strictly above zero would contribute at least $1/r$ times its squared norm. Such a vector contradicts the common bound. The criterion also applies when the spectral edge belongs to continuous spectrum.

In the reconstructed representation the joint energy-momentum spectrum lies in the closed forward cone, and its energy coordinates belong to $\operatorname{spec}(H)$. The spectral inclusion therefore excludes every joint spectral point with energy strictly between zero and $m_*$. It permits continuous positive spectrum.

\section{What remains to establish a Wilson mass gap}
\label{sec:outstanding-estimates}

Theorem~\ref{res:main:theorem.10.35} isolates the dynamical issue. A physical mass is generated on the admissible Wilson cutoffs if their complete effective actions enter a controlled matching regime and the earlier discarded sectors satisfy a common energy estimate. Once these estimates hold, recovery of finite-energy states and their vacuum components preserves the bound in the limit, including for continuous positive spectrum \cite[Proposition~2.5]{r21}. We spell out what would establish these hypotheses for pure Wilson theory.

\paragraph{The exact Wilson trajectory.}
Hypotheses~\suppref{hypothesis.2.22}{S2.22} and \suppref{hypothesis.2.23}{S2.23} concern the complete effective action. Integrating out fine links generates extended interactions even when the bare action contains only plaquette terms. One must control these interactions together with the relevant and marginal counterterms, boundary contributions and large-field histories. The irrelevant terms must contract in scale-dependent locality norms, the gauge identities must hold at every step, and the large-field contributions and accumulated defects must be summable uniformly in spatial volume and ultraviolet depth.

For a chosen gauge-invariant renormalized coupling, the bare relevant and marginal coordinates must be tuned to the prescribed normalization at a fixed physical scale. The trajectory begins with the Wilson irrelevant data and must have the universal asymptotically free behavior with a controlled remainder. Theorem~\ref{res:main:theorem.9.33} treats the resulting mixed boundary problem. Its application requires compatibility where neighboring finite trajectories overlap, with at most the stipulated summable errors, and the same physical normalization across volumes. Hypothesis~\suppref{hypothesis.2.23}{S2.23} also requires uniform bounds on observables at fixed positive physical resolution (Appendix K, \S\,\suppref{section.11}{S11}).

\paragraph{The physical matching estimate.}
To derive the exponent of Hypothesis~\suppref{hypothesis.2.24}{S2.24}, the tuned trajectory must enter the matching window of Hypothesis~\ref{res:main:hypothesis.10.33} with its calibrated physical time step. Either of two estimates suffices at that scale. On the conductance branch one needs a lower bound for the retained slice, coercivity of the complementary transfer form and a bound on the cross term, all at the same target mass. On the localization branch the low- and high-sector estimates must leave a positive lower bound after the localization error and cross coupling are included. A fixed-spacing strong-coupling gap supplies neither the entry into the matching window nor an estimate for the tuned terminal action.

One open estimate on the conductance branch can be stated directly in terms of the Wilson measure. Fix the matching partition and let $M_K$ be the stationary two-time law of the slices at physical separation $\tau=ba_K$, with marginal $\mu_K$. The open problem is to find $\Phi_*>0$, independent of cutoff and spatial volume, such that every union $B$ of matching cells satisfies
\begin{equation}
 M_K(B,B^{\mathrm c})\ \geq\ \Phi_*\,\mu_K(B)
 \qquad\bigl(0<\mu_K(B)\leq\tfrac12\bigr).
\end{equation}
The inequality gives a lower bound on the probability of finding the second slice outside $B$ at time $\tau$, conditional on the first slice lying in $B$, even when $\mu_K(B)$ is arbitrarily small. By \eqref{eq:main:4:4} it gives the coarse-cell contribution $\Phi_*^2/(2\tau)$ to the transfer-form comparison. To obtain the slice bound one must also estimate fluctuations inside each cell, compare the cell energies with the physical transition and verify the positive margin in \eqref{eq:main:4:3}.

\paragraph{The discarded sectors.}
At each earlier exact blocking step the transfer intertwining has zero defect. If the retained range is proper, its orthogonal complement still requires an independent one-step form bound. An onto step gives a unitary equivalence. The weighted comparison losses of Hypothesis~\suppref{hypothesis.8.34}{S8.34} and Eq.~(\suppref{equation.8.122}{S8.122}) must leave a positive residual independent of the blocking depth. Any subsequent comparison must preserve a positive margin in physical units. These estimates, together with either complete terminal estimate, are the infrared inputs of Theorem~\ref{res:main:theorem.10.35}.

\paragraph{Local fields and their physical Hamiltonian.}
Hypotheses~\suppref{hypothesis.2.26}{S2.26} and \suppref{hypothesis.2.27}{S2.27} require two limits of the same stationary states. At each fixed positive physical resolution the regularized laws must be tight. For the unflowed local composites one must construct distributions on separated tests, obtain their restrictions to tests flat on the coincidence diagonals and prescribe an extension, including its contact terms, to all Schwartz tests. The extended family must have Euclidean covariance, symmetry, reflection positivity, locality compatibility, qualitative clustering and order-uniform reconstruction regularity. After the thermodynamic limit it must be independent of the finite-volume boundary conditions. Reconstruction on coincidence-flat tests gives the local Wightman fields. Identifying their full cyclic Hilbert space with the bounded-observable completion requires a vacuum-preserving unitary that intertwines physical-time translations. If this identification uses the positive-time quotient of the full extension, its ordered-time core must be dense there and must implement the same time evolution.

Definition~\suppref{definition.2.19}{S2.19} further requires the curvature-polynomial fields and their gauge identities, the ultraviolet normalization, the stress-energy charges generating translations, and removal of construction-dependent relevant and marginal terms. A centered local vector of positive norm witnesses nontriviality in the physical Hilbert space. A nonzero truncated correlation of order at least three at mutually disjoint supports witnesses a departure from generalized-free behavior independently of contact terms.

Finally, Hypothesis~\suppref{hypothesis.2.28}{S2.28} compares the cutoff forms with the form of this reconstructed Hamiltonian along the chosen continuum sequence. It requires generalized Mosco convergence \cite{r20,r21}, a common constant representing the normalized vacua, and recovery of every limiting form-domain vector with convergence of energies and vacuum components. Definitions~\suppref{definition.2.29}{S2.29}, \suppref{definition.12.1}{S12.1} and \suppref{definition.12.9}{S12.9} specify these conditions. The physical-time criterion of Theorem~\ref{res:main:theorem.12.39} gives an alternative way to establish the comparison and the simplicity of the limiting vacuum from cutoff matrix elements. The estimates for the discarded states and the identification of physical time must ultimately refer to the same Wilson measure. Together they would turn the finite-cutoff bound $c_*\Lambda_{\rm RG}$ into the lower edge estimate \eqref{eq:main:1:2} for local Yang-Mills excitations.
\section{Formal verification in Lean}

\begingroup
\newcommand{\ymref}[2]{\ifdefined\YMreadingcopy #2\else\ref{#1}\fi}
\newcommand{\ymcode}[1]{{\small\texttt{#1}}}
The central question for the formal proof is whether a lower bound in
physical units survives passage from the cutoff Hamiltonians to the
Hamiltonian of the reconstructed local fields. The distinction between
these operators matters. A bound on a retained subspace leaves open
the energy of states orthogonal to it. Even a bound on the full cutoff
space requires a comparison of energies and vacuum components before
it can be used in the continuum.

We formalised two sufficient sets of hypotheses for this passage in
Lean~4 with Mathlib~\cite{YMLean4,YMMathlib}. The file
\ymcode{Joint146.lean} contains the principal declarations in the
namespace \ymcode{YM.OrderedRay.Endpoint}. They are
\ymcode{conditional\_yang\_mills146} and
\ymcode{matched\_spectrum146}. They give stationary realisations of
Theorems~\ymref{thm:conditional-main}{B.32}
and~\ymref{thm:main-construction}{M.36}, respectively.
Both take the physical decay rate and matching data as explicit
arguments. Producing these data simultaneously for a tuned
four-dimensional Wilson family remains open.

\paragraph{The uniform input and its spectral consequences.}
Let $K_i$ be a nonnegative self-adjoint operator on the cutoff Hilbert
space $\mathcal H_i$, and let $P_i$ be the orthogonal projection onto
its full kernel. Write $m>0$ for a common rate in physical time.
The predicate \ymcode{CoreRate122} requires, for every $i$, a dense
subset $D_i$ of $(\ker K_i)^\perp$ such that
\begin{equation}
  \forall v\in D_i\quad \exists C_{i,v}\geq 0\quad
  \forall t\geq 0,\qquad
  \operatorname{Re}\langle v,e^{-tK_i}v\rangle
      \leq C_{i,v}e^{-mt}.
\end{equation}
The prefactor may depend on the cutoff, volume and vector. The rate
is fixed before any of them is chosen. In particular, the hypothesis
already excludes arbitrarily slow decay on the stated dense sets.
The theorem \ymcode{cutoff\_rate122} gives the predicate
\ymcode{PhysicalGap} for every $i$. Its conclusions include
\begin{equation}
\begin{aligned}
 \operatorname{Re}\langle v,K_i v\rangle
    &\geq m\lVert (I-P_i)v\rVert^2
       &&(v\in\operatorname{Dom}K_i),\\
 \lVert(K_i-rI)^{-1}\rVert
    &\leq \frac{1}{\min\{r,m-r\}}
       &&(0<r<m),\\
 \lVert e^{-tK_i}(I-P_i)\rVert
    &\leq e^{-mt} &&(t\geq0),\\
 \operatorname{spec}(K_i)&\subseteq\{0\}\cup[m,\infty).
\end{aligned}
\end{equation}
One can see why a common rate suffices by considering the spectral
measure of $v\in D_i$. Positive mass in $[0,r]$ for $0\leq r<m$
would give a lower bound proportional to $e^{-rt}$, contradicting
the assumed decay at large $t$. Density then removes the spectral
projection on this interval from the centred subspace. This argument
also explains why a vector-dependent prefactor is compatible with a
unit prefactor in the operator bound.

The estimates that would supply such a rate have separate proofs and
premises. Corollary~\ymref{cor:ch9-conductance-global-gap}{J.19}
combines local gaps with conductance, while
Theorem~\ymref{thm:appE-two-block-coercivity}{T.27} bounds a block
operator from estimates on both diagonal blocks and their coupling.
Applying Theorem~\ymref{thm:all-scale-rg}{H.38} requires the marginal
laws and transfer operators to describe the same system.

\paragraph{Recovery of the quadratic form.}
For Theorem~\ymref{thm:conditional-main}{B.32}, the rate holds on the
whole index family. A map $u\colon\mathbb N\to I$ selects the sequence
on which the Wilson observables and the continuum comparison are given.
Let $q$ on $V$ be associated with the reconstructed Hamiltonian $H$,
let $\Omega$ be the unit vacuum and put
$P_\Omega v=\langle\Omega,v\rangle\Omega$.
For each $v\in V$, \ymcode{SelectedRecovery122} supplies a
\emph{single} sequence $v_n\in\operatorname{Dom}K_{u(n)}^{1/2}$ with
\begin{equation}
 v_n\longrightarrow v,\qquad
 P_{u(n)}v_n\longrightarrow P_\Omega v,\qquad
 \lVert K_{u(n)}^{1/2}v_n\rVert^2
       \longrightarrow\operatorname{Re}q(v,v).
\end{equation}
The vector limits use strong convergence in the specified comparison
of varying Hilbert spaces. In particular, recovery of the energy alone
would leave the norm of the centred component undetermined.
Passing the cutoff form inequality to the limit gives
\begin{equation}
 \operatorname{Re}q(v,v)\geq m\lVert v-P_\Omega v\rVert^2 .
\end{equation}
Together with vacuum invariance and a nonzero centred state, this yields
\begin{equation}
 \ker H=\mathbb C\Omega,\qquad
 \lVert e^{-tH}(I-P_\Omega)\rVert\leq e^{-mt}\quad(t\geq0),\qquad
 \Delta:=\min\bigl(\operatorname{spec}(H)\cap(0,\infty)\bigr)\geq m .
\end{equation}
Here \ymcode{ContinuumSpectralConclusion} establishes that the
positive spectrum is nonempty and contains its lower edge. The edge
need not be an eigenvalue.

\paragraph{Convergence of physical-time matrix elements.}
For Theorem~\ymref{thm:main-construction}{M.36}, let $j_n$ and $j$
denote the canonical maps from a common complex test space into the
completions of the cutoff and limiting positive forms. The distinguished
constant has norm one in each completion. In addition to convergence
of the Gram forms and a common rate on this sequence, the hypotheses
include, for all test vectors $f,g$ and all $t\geq0$,
\begin{equation}
 \langle j_nf,e^{-tK_n}j_ng\rangle
     \longrightarrow \langle jf,e^{-tB}jg\rangle .
\end{equation}
The limit generator $B$ acts on the completion of the limiting form.
A supplied unitary $W$ maps its vacuum to $\Omega$ and satisfies
$W e^{-tB}=e^{-tH}W$ in the same physical time. Lean derives
$WBW^{-1}=H$ and $W\operatorname{Dom}B=\operatorname{Dom}H$.
It also proves generalised Mosco convergence of the energies,
convergence of the kernel projections on strongly convergent
sequences, the limiting form bound, $\ker H=\mathbb C\Omega$ and
$\operatorname{spec}(H)\subseteq\{0\}\cup[m,\infty)$.
The unitary identification is essential to the conclusion about the
full local theory.

\paragraph{Matching the dynamics to the fields.}
Both applications use \ymcode{Identification146}. Its five components
specify the common cutoff data, the response of the calibrated
observable, the local operators, the comparison of the prescribed
identities and the transfer of nontriviality witnesses.
Each selected Wilson row identifies its vacuum line and its
one-step heat operator with the corresponding transfer data.
The same stationary law enters the moments of the gauge-invariant
insertions, with contact terms that vanish at separated supports.
In particular, the cutoff equality in Hypothesis~\ymref{hyp:ch12-OS-package}{M.29}
is eventual exact equality for each fixed order, label tuple and
Schwartz test. Distributional convergence alone does not supply it.

Under these hypotheses the formalisation transfers the matched local
limits, the prescribed gauge identities and the stated comparisons
between regularisations. Preservation of the Osterwalder--Schrader
pairing supplies a nonzero vector orthogonal to the vacuum.
A nonzero connected mixed moment at separated supports, together with
the continuation and field decomposition hypotheses, gives a nonzero
connected real-time moment of the same order $n\geq3$. The labels and
test functions may change. The identification of the physical
operator content and the adequacy of the specified gauge and
calibration conditions remain separate mathematical obligations.

\paragraph{Scope of the ultraviolet argument.}
Theorem~\ymref{thm:ch8-YM-uv-trajectory}{I.33} uses a normalised
running coordinate with a uniform bound on the one-step remainder.
For a measured blocking process, \ymcode{identification\_and\_laws146}
requires additional matching and stability hypotheses to transfer the
trajectory and its seventh-order remainder bound to the measured
coupling. Establishing the requisite uniform estimate for the
blocked Wilson action remains open.
In Corollary~\ymref{cor:ch8-not-mass-gap}{I.34},
\ymcode{YM.I34.coordinate\_nonimplication} equips one tuned trajectory
$g_N\to0$ with two independently specified Hamiltonians on $\mathbb C^2$,
\begin{equation}
 H_N^{(1)}=\operatorname{diag}(0,1),\qquad
 H_N^{(2)}=\operatorname{diag}(0,g_N^4).
\end{equation}
Their centred heat norms are $e^{-t}$ and $e^{-tg_N^4}$. Both gaps
are positive at each cutoff. Given $C,m,\delta>0$, take a row with
$a_N\leq\delta$ and $g_N^4<m$. For
$t>\max\{0,\log C\}/(m-g_N^4)$ the second norm exceeds $Ce^{-mt}$.
Thus the coordinate data alone cannot force uniform decay. Whether
the transfer Hamiltonian fixed by the same tuned Wilson action obeys
such an estimate is a different, unresolved question.

\paragraph{Coverage and proof dependencies.}
The accompanying register pairs each numbered result in the detailed
appendices with one or more Lean declarations. It records the source
location, statement digest and declaration names. The shorter
statements in the main text refer to the same results.
\begin{center}
\begin{tabular}{@{}lrr@{}}
\hline
Result class & In the register & With checked references\\
\hline
Theorems & 172 & 172\\
Lemmas & 119 & 119\\
Propositions & 86 & 86\\
Corollaries & 97 & 97\\
\hline
\textbf{Total} & \textbf{474} & \textbf{474}\\
\hline
\end{tabular}
\end{center}
The $2\,322$ result--declaration pairs involve $1\,639$ distinct
theorem names. Some proofs use several declarations and some
declarations serve several results. The wider audit checks $1\,871$
designated declarations individually. It inventories $120$ definitions
and $33$ hypotheses separately. The figure $474/474$ measures
coverage of the revised register. Comparing the precise hypotheses,
quantifiers and conclusions with the prose requires mathematical
review, including for material outside the register.

The audit checks the declaration kind and originating module and
collects the transitive axiom dependencies of every local theorem.
Across $3\,107$ local modules it recorded $26\,843$ distinct theorem
names, including generated declarations. The only permitted axioms
were \ymcode{propext}, \ymcode{Classical.choice} and
\ymcode{Quot.sound}. The audit found no project axiom, no theorem
depending on \ymcode{sorryAx} and no unsafe or partial theorem.
It lists $74$ unsafe or partial non-theorem declarations separately.
An explicit mathematical hypothesis is an argument to a theorem.
It therefore requires independent justification even when the
theorem passes the axiom check.

\paragraph{Reproducibility and code availability.}
The archived development uses Lean~4.36.0 and the Mathlib revision
pinned in \ymcode{lake-manifest.json}. The combined import is
\ymcode{YangMills146.lean}. The recorded verification checked source
and object hashes for $3\,093$ prerequisite modules, then elaborated
and replayed the $14$ new modules through the kernel. The inherited
signature and axiom report was byte-identical after extending the
imports. This was a staged verification.

The formalisation is available as
\href{https://github.com/aslone186/yang-mills-mass-gap-lean/releases/tag/v1.0.0}{\emph{Yang-Mills Mass Gap Lean Code}, version~1.0.0},
in the project repository~\cite{YMLeanRepo}. The
\href{https://github.com/aslone186/yang-mills-mass-gap-lean/releases/download/v1.0.0/Yang-Mills.Mass.Gap.Lean.Code.zip}{proof archive}
listed under \emph{Assets} contains the audited sources, build
instructions, full theorem types and correspondence tables.
The register distinguishes declarations associated with a result
from those on which a principal theorem depends.
\endgroup
\section{Conclusion}
Conclusion
Exact blocking can discard a low-energy excitation while reproducing the time evolution of every state it retains. We give two sufficient criteria for a gap at the matching scale, one based on the conductance of the time-slice dynamics and the other on localization of the Hamiltonian. Each requires estimates for the complementary states and their coupling to the retained states. To carry the gap back to the fine lattice, one must also bound the energies of the states discarded at each earlier step. If the accumulated losses leave a fixed positive margin, a single lower bound in physical units holds for all spatial volumes and all sufficiently fine lattices on the chosen Wilson trajectory.

The gap survives the continuum limit if every continuum state of finite energy can be approximated by lattice states whose energies and overlaps with the vacuum converge to its own. We give a way to test this condition using bounded gauge-invariant observables that generate a dense set of states both on the lattices and in the limit. Convergence of their matrix elements of Euclidean time evolution at each fixed physical time, including zero, gives the required approximation in norm and energy. The identity observable represents the normalized vacuum throughout, so the same approximation recovers the vacuum overlap as well.

To complete the argument for four-dimensional pure Yang–Mills theory, one must still control the tuned Wilson trajectory, prove these estimates and convergence properties along it, and construct and identify the renormalized local fields from the same lattice measures. The full space generated by those fields must agree with the limiting space of bounded observables under an identification that preserves the vacuum and physical time evolution. Under these hypotheses the reconstructed theory has a unique vacuum. The gap above it is at least a fixed positive multiple of the scale set by the short-distance coupling, even if the positive spectrum begins at a continuous threshold.
\clearpage
\setlength{\MainHOffset}{\hoffset}
\setlength{\MainVOffset}{\voffset}
\newgeometry{textwidth=151.2mm,textheight=222mm,top=25mm,footskip=10mm}
\setlength{\hoffset}{0pt}\setlength{\voffset}{0pt}
\begingroup
\let\exp\AppendixExp
\let\log\AppendixLog
\setlength{\emergencystretch}{2em}
\setlength{\arraycolsep}{2pt}
\widowpenalty=1000\clubpenalty=1000
\hypertarget{proof.start}{}\bookmark[level=0,dest=proof.start]{Appendices A-U. Guide to the proofs}
\makeatletter
\addtocontents{toc}{\protect\contentsline{section}{Appendices A-U\quad Guide to the proofs}{\thepage}{proof.start}\protected@file@percent}
\let\AppSavedAddContentsLine\addcontentsline
\def\addcontentsline#1#2#3{\def\AppTargetFile{#1}\def\AppTOCFile{toc}%
  \ifx\AppTargetFile\AppTOCFile\else\AppSavedAddContentsLine{#1}{#2}{#3}\fi}
\makeatother
\section*{Appendices A-U. Guide to the proofs}
\noindent The table links sections~1-8 to their detailed derivations.
The S-prefixed identifiers used in the main text mark concise statements and selected equations.
The full derivations use the appendix letter. For example,
\sref{theorem.2.32}{Theorem S2.32} and Theorem~\ref{thm:conditional-main}
give the conditional mass-gap statement in its two formulations.
The \hyperlink{proof.rev.locations}{index} lists the S-prefixed items by subject and page.

\medskip
\noindent\begin{tabular}{@{}>{\raggedright\arraybackslash}p{.69\linewidth}@{\hspace{.025\linewidth}}>{\raggedright\arraybackslash}p{.28\linewidth}@{}}
\hline
\textbf{Section of the main text} & \textbf{Appendices}\\
\hline
\Main{section.1}{1.\ Introduction} & \ref{sec:introduction}, \ref{ch:main}\\
\Main{section.2}{2.\ The Wilson transfer Hamiltonian} & \ref{ch:finite}, \ref{ch:equivariant-expanded}, \ref{ch:heat-expanded}, \ref{ch:strong-expanded}, \ref{app:rp}, \ref{app:harmonic}, \ref{app:polymer}, \ref{app:spectral-multipliers-expanded}\\
\Main{section.3}{3.\ Exact blocking and the tuned ultraviolet trajectory} & \ref{ch:blocking}, \ref{ch:rg}, \ref{ch:uv}\\
\Main{section.4}{4.\ Ultraviolet-to-infrared mass generation} & \ref{ch:uvir}, \ref{app:forms}\\
\Main{section.5}{5.\ Stationary cutoff states and continuum observables} & \ref{ch:continuum}\\
\Main{section.6}{6.\ Spectral convergence and persistence of a common threshold} & \ref{ch:spectral-convergence}, \ref{app:mosco}\\
\Main{section.7}{7.\ Local reconstruction and the continuum mass gap} & \ref{ch:reconstruction}\\
\Main{section.8}{8.\ What remains to establish a Wilson mass gap} & \ref{ch:main}, \ref{ch:optional}, \ref{sec:conclusion}\\
\hline
\end{tabular}\par\medskip
\appendix
\makeatletter
\def\@seccntformat#1{\ifcsname AppFormat@#1\endcsname\csname AppFormat@#1\endcsname\else\csname the#1\endcsname\quad\fi}
\def\AppFormat@section{Appendix~\thesection\enspace}
\makeatother
\section{Physical normalization and the gauge-invariant spectrum}
\label{sec:introduction}
\bookmark[level=1,dest=appendix.A]{Appendix A. Physical normalization and the gauge-invariant spectrum}
\Dtopic{note.1.0}{The physical spectral observable}
Yang-Mills theory arose from the extension of the gauge principle to non-Abelian symmetry groups \cite{r1}. It now provides the mathematical structure underlying the gauge sector of the Standard Model and, in particular, the description of the strong interaction. Perturbative renormalizability established the consistency of its short-distance expansion \cite{r2}, while asymptotic freedom showed that the effective interaction becomes weak at sufficiently high energies \cite{r3,r4}. The same renormalization mechanism introduces an intrinsic scale into a classical theory containing no mass parameter. The long-distance spectrum is therefore governed by genuinely nonperturbative dynamics: asymptotic freedom controls the ultraviolet regime but does not establish the existence of the quantum theory at all scales or the emergence of a positive mass threshold.

The existence problem asks for a nontrivial four-dimensional quantum Yang-Mills theory for a compact simple gauge group satisfying the required axioms of relativistic quantum field theory. The spectral condition requires that the Hamiltonian in the vacuum representation has an isolated vacuum and that the remainder of its spectrum is separated from the vacuum by a strictly positive amount. These requirements form the Yang-Mills existence and mass-gap problem \cite{r5}. The problem remains open, despite substantial progress in perturbative gauge theory, lattice gauge theory, constructive field theory, and renormalization-group analysis; see \cite{r6} for a modern mathematical perspective.

A mass gap is a statement about the spectrum of the physical Hamiltonian on the gauge-invariant Hilbert space. Confinement concerns the behavior of charged probes and nonlocal observables, and its precise formulation depends on the global gauge group, the available matter fields, and the class of observables under consideration. Wilson's lattice formulation made this distinction particularly concrete by relating confinement in a strong-coupling regime to the behavior of Wilson loops \cite{r7}. Although confinement and a positive mass gap are expected to coexist in pure four-dimensional Yang-Mills theory, neither property follows from the other without additional hypotheses. In particular, a strong-coupling area law at fixed lattice spacing does not construct the continuum theory or determine the complete physical spectrum.

\Dtopic{note.1.1}{The regulated transfer operator and its physical time}
A sufficiently regular and reflection-positive family of Euclidean correlation functions determines, through Osterwalder-Schrader reconstruction, a Hilbert space, a vacuum, a positive time-translation semigroup, and a self-adjoint Hamiltonian \cite{r8,r9,r10}. Reflection positivity is therefore indispensable, but it is not by itself a construction of the continuum theory. One must also establish the remaining Euclidean axioms, control the infinite-volume and zero-cutoff limits, prove nontriviality, identify the limiting observables with those of pure Yang-Mills theory, and verify that the reconstructed vacuum sector is the intended physical sector.

Wilson's lattice gauge theory supplies a gauge-invariant ultraviolet regulator in which the basic variables take values in a compact group and the finite-volume functional integral is well defined. For the standard reflection-positive lattice action, one can construct a positive transfer operator and hence a regulated Hamiltonian \cite{r11,r12}. Character and cluster expansions give rigorous control of gauge-invariant observables in suitable strong-coupling domains, including exponential correlation estimates and confinement criteria \cite{r12,r13}. These results are decisive at fixed cutoff, but their convergence domains do not reach the weak-bare-coupling regime required by the asymptotically free continuum limit. A continuum mass gap therefore cannot be inferred by holding a strong-coupling lattice estimate fixed while sending the lattice spacing to zero.

The spectral contraction of a transfer operator is dimensionless, whereas a mass is an inverse physical length. The conversion between the two depends on the temporal lattice spacing represented by a transfer step. Since renormalization-group blocking changes that spacing, transfer estimates obtained at different scales cannot be compared without explicitly tracking their physical-time normalization. A contraction bound expressed only in lattice units is not, by itself, a cutoff-independent lower bound on physical energy. The physical duration at every step therefore enters any comparison along a chain of blockings.

\Dtopic{note.1.2}{The complete effective action}
Renormalization-group evolution connects the weakly coupled ultraviolet regime with the nonperturbative infrared regime \cite{WilsonKogut1974}. Its exact implementation is considerably more demanding than the perturbative running of a single coupling. Integrating out fine variables generates an expanding family of gauge-invariant interactions, including extended loops, quasilocal polymer terms, anisotropic corrections, boundary contributions, and large-field histories. A rigorous trajectory must control the complete effective action rather than a selected coupling or a small-field truncation. It must also preserve the structures required for reconstruction and spectral analysis, or replace them by an explicitly equivalent enlarged-state construction.

Ba\l{}aban's multiscale analysis of four-dimensional lattice gauge theory includes the generation of effective actions in small-field regions, convergent renormalization expansions, and the localization and control of large-field contributions \cite{r15,r16,r17}. Magnen, Rivasseau, and S\'en\'eor constructed four-dimensional Yang-Mills theory with an infrared cutoff \cite{r18}. These results demonstrate that substantial portions of the ultraviolet problem are accessible to constructive methods. They do not, however, provide a complete all-scale construction with the infrared cutoff removed, nor do they prove a cutoff- and volume-uniform physical spectral gap for the full theory. The unresolved passage from controlled ultraviolet evolution to a quantitatively gapped infrared theory remains one of the central obstacles.

Gauge symmetry introduces additional geometric complications. Non-Abelian orbit spaces generally admit no global continuous gauge choice of the type that would reduce the theory everywhere to a single regular coordinate chart \cite{Singer1978}. Reducible configurations, stabilizer changes, nontrivial holonomies, center sectors, and large-field regions must therefore be accommodated without relying on a globally smooth gauge slice. Local gauge fixing can be useful within a controlled region, but a complete argument must either remain gauge invariant or prove that all local descriptions, singular strata, Jacobians, and exceptional sectors are uniformly compatible with the required estimates.

\Dtopic{note.1.3}{Ranges tested by physical observables}
A Hamiltonian gap implies exponential temporal decay of vacuum matrix coefficients for centered observables. Conversely, diagonal decay with one common positive exponent on a norm-dense physical core suffices to exclude spectrum below that exponent even when the finite prefactor depends arbitrarily on the observable. What fails to imply a full gap is a family of observable-dependent exponents with no common positive lower bound, or decay proved only on a set that is not dense after imposing gauge invariance and completing the Osterwalder-Schrader quotient. A proof of local clustering must therefore establish both the common decay rate and density of the controlled physical vectors before it can be interpreted as a full spectral-gap theorem.

Exact blocking embeds the coarse physical Hilbert space as a reducing subspace of the fine transfer operator, with both transfer defects equal to zero. The range also reduces the bounded gauge-invariant coarse time-zero multiplications and contains the vacuum. If the vacuum is cyclic for these operators and the transfer operator, the embedding is onto and the physical Hamiltonians are unitarily equivalent. No sector is then eliminated. If the exact embedding has a nonzero orthogonal complement, the fine gap is the minimum of the retained and complementary gaps, and a reverse gap conclusion still requires a uniform complementary lower bound. At the matching scale the conductance branch uses a different embedding, containing only single-slice coarse observables; its range need not reduce the transfer operator, and its complementary coercivity and cross term require separate control. These estimates must be uniform in the lattice spacing, volume, blocking depth, boundary data, large-field configurations, and gauge-orbit strata. Labeling the complementary variables as high-frequency modes does not supply them.

Small multiplicative and additive losses at a single scale need not remain small over the logarithmically increasing number of ultraviolet scales. Multiplicative defects must be combined through their exact logarithmic budget, and additive defects must be controlled in physical units. A scale-by-scale perturbative estimate is therefore insufficient unless the complete accumulated loss is finite and leaves a strictly positive margin. Each additive defect enters with the product of comparison factors for the steps through which it is transported.

\Dtopic{note.1.4}{Recovery of states and the Wilson hypotheses}
The continuum comparison involves varying Hilbert spaces. Regulated theories at different lattice spacings and volumes need not act on a common space, and an arbitrary identification can conceal loss of states or collapse of nonvacuum vectors into the vacuum. Mosco convergence supplies a natural variational framework for convergence of closed quadratic forms \cite{r20}; its extension to varying Hilbert spaces provides a corresponding theory of spectral structures and semigroups \cite{r21}. For the gap-transfer argument used here, a cutoff-uniform lower
bound is combined with the recovery and vacuum-compatibility conditions
of \Cref{def:vacuum-recovery}.  These conditions concern recovery of
limiting vectors; they do not require every normalized cutoff nonvacuum
sequence to have a nonzero limit.  Nontriviality of the limiting theory
is a separate requirement.

Three comparisons specify the content of the energy bound. At fixed regulator, coercivity of the physical form, exclusion of low-energy spectrum and norm decay of the semigroup are equivalent at the specified physical-time normalization. Exact blocking gives the spectrum on the reducing retained space, and cyclicity gives equality with the full fine spectrum. A proper range requires a complementary bound. The single-slice compression at the matching scale instead uses a two-block estimate, and any approximate transport must retain a positive residual after the accumulated defects. In the continuum comparison vacuum-compatible recovery transfers the common bound to the limiting closed form. The dynamical inequalities entering these comparisons must be verified on the Wilson family.

The Wilson application uses six hypotheses. The first is an all-scale, gauge-compatible renormalization construction for the complete regularized theory. The second is uniform control of the tuned asymptotically free trajectory throughout the ultraviolet regime. The third is a cutoff- and volume-uniform physical coercivity mechanism connecting that trajectory to a gapped infrared theory. The fourth is continuum compactness together with the complete Euclidean axioms needed for Osterwalder-Schrader reconstruction. The fifth is identification of the limiting theory as pure Yang-Mills theory, including the exclusion of residual regulators, additional fields, and unintended operators. The sixth is vacuum-compatible convergence of the physical forms with the prescribed vacuum projections and the associated comparison of physical-time semigroups and spectral projections at continuity points. The third input assumes a model-dependent gap in physical units. Verifying it requires infrared information in addition to asymptotic freedom and convergence of the forms.

Deriving the cutoff mass-generation estimate from the Wilson action requires three dynamical estimates whose proofs remain outstanding. One must prove that the exact tuned Wilson trajectory enters a precisely defined infrared domain while retaining every generated interaction and every large-field sector. One must prove a robust physical transfer gap throughout that domain, uniformly in the cutoff and spatial volume. Finally, on the conductance branch one must prove the matching-scale transfer-form lower bound on states orthogonal to the coarse time-zero observables, together with the cross estimate required to retain the stated physical mass, and control every earlier nonzero exact complement. Perturbative beta functions do not imply the first statement, fixed-cutoff strong-coupling expansions do not imply the second in the required continuum regime, and exact transfer intertwinement alone supplies neither the matching comparison nor any nonzero complementary bound. The conditional continuum result applies once these estimates and the hypotheses identifying the reconstructed fields hold along the same trajectory.

All three comparisons use the stationary Wilson state and its physical clock. The finite-cutoff transfer construction fixes that clock, the multiscale estimates retain its normalization, and recovery of the forms refers to the corresponding continuum semigroup. Spatial-volume and cutoff limits must be taken in the order specified by the state construction.

\section{Spectral criteria and the conditional continuum theorem}
\label{ch:main}
\bookmark[level=1,dest=appendix.B]{Appendix B. Spectral criteria and the conditional continuum theorem}
\begingroup
\hypertarget{support.letter1}{}
\topic{guide.0}{The conditional gap and its spectral meaning}
\hypertarget{proof.rev.guide}{}
A transfer bound is first obtained on a lattice at fixed physical normalization. The question at the next scale is which physical states that bound tests. At an exact blocking step the only untested states lie in the orthogonal complement of the coarse space. In the continuum the analogous question concerns the range of the map from bounded observables to local fields. The arguments below specify the estimate or identification at each of these two places.

\sresult{theorem.2.32}{Theorem S2.32 (conditional mass gap).}
Let the Wilson family satisfy \sref{hypothesis.2.22}{S2.22}-\sref{hypothesis.2.24}{S2.24}
and \sref{hypothesis.2.26}{S2.26}-\sref{hypothesis.2.28}{S2.28}.
The resulting local observable theory on $\mathbb R^{1,3}$ is nontrivial and satisfies the pure Yang-Mills identification criterion for the specified compact simple group. Its Hamiltonian has a simple vacuum and
$\operatorname{spec}(H)\subset\{0\}\cup[m_*,\infty)$.
Here $m_*$ is measured in physical time on the same family on which the local fields are constructed.

\emph{Proof.} The renormalization and tuning assumptions select the cutoff theories. The Euclidean and identification assumptions supply the physical reconstruction in \sref{proposition.2.14}{S2.14}. At each cutoff positivity of the spectral measure turns the common decay exponent into the form bound of \sref{lemma.2.25}{S2.25}. On a sequence recovering the energy and vacuum component of a continuum vector, the same inequality passes to the limit by \sref{theorem.2.30}{S2.30}. Hypothesis \sref{hypothesis.2.28}{S2.28} specifies a rank-one zero-energy projection and identifies the limiting form with that of the local physical Hamiltonian. A centered local vector of positive norm ensures that its vacuum complement is nonzero. In the alternative proof in \sref{theorem.12.39}{S12.39} simplicity of the limiting vacuum follows from coercivity on the complement of the constant.\hfill$\square$

\label{supp:open}
For the family in \Main{section.8}{section~8}, a cutoff-uniform bound in physical units must be established before any passage to the continuum. There are two sufficient routes to the matching estimate. Both require control of all states removed in earlier blocking steps. The continuum questions then concern the same sequence of states and the same choice of clock. We state the common conditions first and give their quantitative versions in the corresponding appendices.

\topic{guide.27}{Six inputs on a single family of physical states}
\sresult{hypothesis.2.22}{Hypothesis S2.22 (all scales of the Wilson action).}
Construct a sequence of pure Wilson theories at spacings tending to zero and an exact gauge-invariant blocking for which the effective interactions stay in the stipulated renormalization-group Banach spaces at every ultraviolet and intermediate scale. Resolve the relevant, marginal, irrelevant and large-field contributions. The irrelevant terms must contract in the scale-dependent locality norms, the large-field contributions must be summable and the gauge identities must be preserved. The defects accumulated over the $O(|\log a|)$ scales must be summable uniformly in volume and spacing.

\sresult{hypothesis.2.23}{Hypothesis S2.23 (ultraviolet trajectory).}
Choose a gauge-invariant renormalized coupling. The relevant and marginal bare parameters are to be tuned to the physical terminal data, with Wilson irrelevant data at the cutoff, so that the exact evolution has the universal asymptotically free ultraviolet behavior with a controlled remainder. Prove compatibility of the finite trajectories where their scales overlap, under the exact or summably defective comparison in \sref{hypothesis.9.31}{S9.31}. The observables at fixed positive physical resolution must have the uniform bounds required for probability compactness. Local unsmoothed products require their own renormalization and distributional convergence.

\sresult{hypothesis.2.24}{Hypothesis S2.24 (one rate in physical time).}
On the trajectory in S2.23 the cutoff Hamiltonians $H_a$ have normalized vacua and $P_a=E_{H_a}(\{0\})=|\Omega_a\rangle\langle\Omega_a|$. Find $m_*>0$ and $\bar a>0$, independent of spatial volume, such that at every admissible $a\le\bar a$ there is a norm-dense gauge-invariant $D_a\subset(I-P_a)\mathcal H_a$ with
\begin{equation}
  \langle v,e^{-tH_a}v\rangle\le C_{a,v}e^{-m_*t},\qquad v\in D_a,\quad t\ge0.
\end{equation}
The prefactor is finite for each fixed theory and vector. The same exponent is required across the entire family. Under \sref{theorem.10.35}{S10.35} and the state and insertion identifications of \sref{proposition.11.25}{S11.25}, the renormalization-group estimate supplies the rate on the admissible sequence $a_{\rm cut,N}=L^{-N}a_{\rm phys}$. Any claim for additional spacings requires estimates at those spacings too.

\sresult{hypothesis.2.26}{Hypothesis S2.26 (compact laws and local distributions).}
At fixed positive physical resolution establish tightness in the prescribed topology. Independently, construct the unflowed gauge-invariant local Schwinger distributions from the same Wilson family on separated tests and obtain the restrictions on coincidence-flat Schwartz tests used in physical reconstruction. Prescribe their extension to all Schwartz tests, including its contact terms. After the thermodynamic limit this local family must be independent of the finite-volume boundary data and have Euclidean covariance, symmetry, locality compatibility, reflection positivity, qualitative clustering, physical nontriviality and the order-uniform reconstruction regularity of \sref{definition.13.6}{S13.6}. Identify the bounded-observable completion unitarily with the full ordered-time cyclic physical reconstruction, preserving the vacuum and intertwining its physical-time semigroups. If the chosen route passes through the larger quotient of the full contact extension, establish ordered-core density and compatibility of time evolution there or identify the physical completion independently. The regularized probability laws alone do not determine this local extension or the unitary.

\sresult{hypothesis.2.27}{Hypothesis S2.27 (identification of pure Yang-Mills theory).}
Verify \sref{definition.2.19}{S2.19} for these local fields. Their field content, Ward identities, ultraviolet and stress-energy normalizations, local and interaction witnesses, and removal of construction-dependent relevant or marginal terms must all hold in the same continuum theory. In particular the stress-energy charges used to identify translations must generate the translations of that theory on the stated common domain.

\sresult{hypothesis.2.28}{Hypothesis S2.28 (physical comparison across cutoffs).}
On the chosen $a_n\downarrow0$, realize the cutoff and reconstructed continuum spaces in the comparison system of \sref{definition.12.1}{S12.1}. Require generalized Mosco convergence of their nonnegative closed physical Hamiltonian forms as in \sref{definition.12.9}{S12.9}. For the six-hypothesis theorem the zero-energy projections on both sides are rank one. The common element $1$ represents the normalized vacua at each cutoff and in the limit. Each $u$ in the limiting form domain must admit the recovery of vectors, energies and vacuum components specified in \sref{definition.2.29}{S2.29}. Mosco recovery and the weak lower bound give convergence of the recovered energies. Convergence of the common constant and its scalar products gives convergence of the projected components. The limiting form must be the form of the reconstructed physical Hamiltonian. The matrix-element route in \sref{theorem.12.39}{S12.39} provides the alternative derivation of a simple limiting vacuum.

\topic{guide.1}{Which Euclidean estimates test the whole spectrum?}
\sresult{theorem.2.5}{Theorem S2.5 (spectral criteria).}
For a nonnegative self-adjoint $H$ set $P_0=E_H(\{0\})$ and $h[u]=\|H^{1/2}u\|^2$. For $m>0$ the following conditions are equivalent:
\begin{align*}
 &\operatorname{spec}(H)\subset\{0\}\cup[m,\infty),&
 &h[u]\ge m\|(I-P_0)u\|^2\quad (u\in\operatorname{Dom}h),\\
 &\|e^{-tH}(I-P_0)\|\le e^{-mt}\quad(t\ge0),&
 &\|(H+\lambda)^{-1}(I-P_0)\|\le (m+\lambda)^{-1}\quad(\lambda>0).
\end{align*}
Equivalently, $|\langle u,e^{-tH}(I-P_0)v\rangle|\le e^{-mt}\|u\|\|v\|$ for every pair of vectors. Spectral separation gives the three operator and form bounds by integration of the corresponding multipliers on $[m,\infty)$. If a spectral projection onto $(0,r]$, $r<m$, were nonzero, a unit vector in its range would have energy at most $r$, semigroup norm at least $e^{-rt}$ and shifted resolvent norm at least $(r+\lambda)^{-1}$. Each bound therefore excludes that projection. The matrix-element and operator bounds agree by Hilbert-space duality.

\sresult{proposition.2.6}{Proposition S2.6 (a dense family of diagonal tests).}
Suppose $D$ is norm dense in $(I-P_0)\mathcal H$. For each $v\in D$ suppose that $\langle v,e^{-tH}v\rangle\le C_v e^{-mt}$ at all $t\ge0$, with $m>0$ fixed. For $0<r<m$ the spectral measure gives
\begin{equation}
 e^{-rt}\|E_H((0,r])v\|^2\le\langle v,e^{-tH}v\rangle\le C_v e^{-mt}.
\end{equation}
First let $t$ tend to infinity with $v$ fixed. The bounded projection annihilates $D$, hence also its closure. Taking $r\uparrow m$ proves spectral separation and the semigroup bound of S2.5. No comparison between the constants for different vectors is needed.

\sresult{corollary.2.8}{Corollary S2.8 (multiplicity of zero).}
Let $\Omega$ be an invariant unit vector. If the semigroup matrix elements on a dense set converge at large time to $\langle u,\Omega\rangle\langle\Omega,v\rangle$, then $P_0=|\Omega\rangle\langle\Omega|$. Indeed, the spectral theorem gives $e^{-tH}\to P_0$ strongly. The two bounded projections agree on a dense set of matrix elements. The rate of this convergence remains undetermined.

\sresult{lemma.2.9}{Lemma S2.9 (energy and one-step decay).}
At spacing $a>0$ let $T_a=e^{-aH_a}$, $P_a=E_{H_a}(\{0\})$, and suppose the vacuum complement is nonzero. If $m_a=\inf(\operatorname{spec}H_a\setminus\{0\})$, the one-step gap is $\delta_a=1-\|T_a(I-P_a)\|=1-e^{-am_a}$. The infimum of the Rayleigh quotient for $(I-T_a)/a$ on that complement is $\delta_a/a$. These identities follow by taking the supremum of $e^{-aE}$ over the positive spectrum. Integration of $e^{-s}$ from $0$ to $am_a$ gives
\begin{equation}
 e^{-am_a}m_a\le \delta_a/a\le m_a .
\end{equation}
In particular if $m_a\to m\in(0,\infty)$ as $a\downarrow0$, then $\delta_a/a\to m$.

\sresult{lemma.2.25}{Lemma S2.25 (uniform cutoff coercivity).}
Apply S2.6 to each $H_a$ under \sref{hypothesis.2.24}{S2.24}. Its conclusion holds with the same $m_*$ at every admissible cutoff and volume. By S2.5 this yields both $h_a[u]\ge m_*\|(I-P_a)u\|^2$ and $\|e^{-tH_a}(I-P_a)\|\le e^{-m_*t}$.

\sresult{definition.2.29}{Definition S2.29 (recovery of the vacuum component).}
Take nonnegative closed forms $h_n,h$ and projections $P_n,P$ onto their zero-energy spaces. For each $u\in\operatorname{Dom}h$ require vectors $u_n\in\operatorname{Dom}h_n$ such that $u_n\to u$, $h_n[u_n]\to h[u]$ and $P_nu_n\to Pu$. Here strong vector convergence is that of \sref{definition.12.2}{S12.2} in a comparison system as in \sref{definition.12.1}{S12.1}. Another sufficient realization uses isometric embeddings $\jmath_n,\jmath$ in a common Hilbert space and norm convergence of the embedded vectors and projected vectors, with the same energy convergence.

\sresult{theorem.2.30}{Theorem S2.30 (persistence of coercivity).}
Suppose S2.29 holds and $h_n[v]\ge m_*\|(I-P_n)v\|^2$ for every form-domain vector and every $n$. Given $u$ of finite limiting energy, take its recovery sequence. Both $u_n$ and $P_nu_n$ converge strongly; their difference has norm converging to $\|(I-P)u\|$. Taking the limit in the cutoff inequality gives $h[u]\ge m_*\|(I-P)u\|^2$. If $h$ is the Hamiltonian form and $P=E_H(\{0\})$, S2.5 gives the desired spectral exclusion. This argument does not require compact resolvents.

\topic{guide.2}{Reconstruction from positive times}
\sresult{theorem.2.12}{Theorem S2.12 (physical reconstruction).}
Take the normalized local Euclidean family with the regularity, Euclidean covariance, symmetry, reflection positivity and cluster assumptions of \sref{definition.13.6}{S13.6}. Its restrictions to tests vanishing to every order on all pair-coincidence diagonals determine the cyclic positive-energy Wightman representation up to unitary equivalence. The ordered positive-time construction and the growth bound are given in \sref{theorem.13.7}{S13.7}. Gauge-invariant tensor observables are the fields to which this reconstruction applies. The Euclidean contact extension on general Schwartz tests is separate input.

\sresult{definition.2.13}{Definition S2.13 (the additional bounded-net hypothesis).}
Write $\phi(f)$ for the reconstructed fields on their common invariant domain. For every Hermitian test field require essential self-adjointness there. At spacelike separated supports require the self-adjoint closures to commute strongly. The local algebra for $O$ is the von Neumann algebra generated by the spectral projections of the closures for Hermitian tests supported in $O$. Require the algebras so obtained, taken together, to have cyclic vacuum. Domain-level Wightman locality alone does not entail strong commutation of closures.

\sresult{proposition.2.14}{Proposition S2.14 (the local observable theory).}
For tests $F,G$ in the ordered positive-time polynomial core of S13.7, let $S$ denote the prescribed Euclidean family; only its restriction away from coincidences enters here. Time reflection includes conjugation. The physical scalar product is

\begin{equation*}
 \langle[F],[G]\rangle_{\rm OS}=S((\Theta F)G). \tag{\stagdest{equation.2.51}S2.51}\label{proof.folio:equation.2.51}
\end{equation*}
For $(\tau_t f)(x^0,\mathbf x)=f(x^0-t,\mathbf x)$ one has

\begin{equation*}
 e^{-tH}[G]=[\tau_tG],\qquad
 \langle[F],e^{-tH}[G]\rangle_{\rm OS}=S((\Theta F)\tau_tG),\qquad t\ge0 . \tag{\stagdest{equation.2.53}S2.53}\label{proof.folio:equation.2.53}
\end{equation*}
Reflection positivity gives the quotient by the null space. Ordered Euclidean time translations act there as a contraction semigroup and extend to the physical completion. The reconstruction theorem gives local fields on their common invariant domain and the extremal cluster property gives a unique translation-invariant vacuum. Under the physical nontriviality and identification clauses in \sref{definition.2.19}{S2.19} the theory realizes the prescribed Yang-Mills observable sector. For the larger quotient of an independently extended Euclidean functional, use the density and time-evolution matching of \sref{hypothesis.13.29}{S13.29} wherever that quotient is identified with this physical space. Under S2.13, covariance of the closed fields gives covariance of their spectral projections. Their strong commutation and global cyclicity give the corresponding bounded local net.

\sresult{lemma.2.18}{Lemma S2.18 (a witness for the chosen fields).}
A nonzero truncated Schwinger function of order $n\ge3$ on tests with mutually disjoint supports excludes a generalized-free law for the stated field family. In a centered generalized-free family all such truncations vanish, and a contact distribution on a pair diagonal evaluates to zero on the chosen tests. This test depends on which fields have been chosen. A composite field of an underlying Gaussian theory can itself have nonzero higher truncations.

\sresult{definition.2.19}{Definition S2.19 (identification of the Yang-Mills fields).}
The renormalized invariant polynomials in curvature and its covariant derivatives, after the required operator mixing, must separate the local physical states generated from the vacuum. A specified gauge-invariant observable fixes the coupling, with pure Yang-Mills ultraviolet running and the corresponding normalization of the curvature-squared operator. The physical correlations obey the Ward or equivalent cohomological identities excluding gauge-breaking relevant or marginal interactions. The normalized stress tensor, or equivalent local construction of translation charges, must implement translations in the reconstructed representation. Regulator masses, horizon deformations, gauge-breaking interactions, auxiliary filters, boundary terms and construction-dependent relevant couplings must disappear from the matched continuum observables. The local algebra must create a nonvacuum vector and the specified generating family must satisfy the interaction test of the construction, as in S2.18. A positive ordinary variance before reflection and passage to the quotient does not by itself establish a physical excitation.

\sresult{corollary.2.33}{Corollary S2.33 (connected physical correlations).}
Let $P=|\Omega\rangle\langle\Omega|$ in S2.32. For $F,G$ for which the physical matrix-element identity (S2.53) holds, put $[F]_0=(I-P)[F]$. The connected correlation is $\langle [F]_0,e^{-tH}[G]_0\rangle$. Cauchy-Schwarz and S2.5 bound its absolute value by $e^{-m_*t}\|[F]_0\|\|[G]_0\|$.

\endgroup
\Dtopic{full.2}{The continuum theorem on a common Wilson family}
The four-dimensional Yang-Mills existence and mass-gap problem asks for a nontrivial quantum field theory associated with a compact simple Lie group, defined on four-dimensional space-time, satisfying axiomatic properties at least as strong as the accepted Wightman or Osterwalder-Schrader frameworks, and possessing a strictly positive physical mass gap \cite{r5}.  The problem has two logically distinct components.  One must first construct a continuum quantum theory and identify it as pure Yang-Mills rather than as an unrelated gauge-invariant model.  One must then prove that the generator of physical time translations has an isolated vacuum eigenvalue and no spectrum in a nonempty interval immediately above it.  Neither a fixed-lattice theory, a formal perturbation series, a sequence of unverified effective actions, nor a subsequential weak limit whose axiomatic and ultraviolet properties remain unidentified suffices for this purpose. The physical target is most cleanly stated in the observable sector.  Let \(\mathcal P_+^\uparrow\) denote the proper orthochronous Poincar\'e group and let \(V_+\subset\mathbb R^{1,3}\) be the closed forward light cone.\Dtopic{technical.0}{Local observables and the spectral gap}
\begin{definition}[Observable relativistic quantum field theory]
\label{def:observable-qft}
An observable relativistic quantum field theory is a quadruple
\((\mathcal H,U,\Omega,\mathfrak A_{\mathrm{obs}})\) with the following
properties.  The space \(\mathcal H\) is a separable complex Hilbert
space.  The map \(U\) is a strongly continuous unitary representation
of \(\mathcal P_+^\uparrow\) whose translation spectrum is contained
in \(V_+\).  The vector \(\Omega\in\mathcal H\) is normalized and
invariant under \(U\).
The observable family is generated by gauge-invariant
operator-valued tempered distributions \(\phi\) on a common invariant
dense domain \(\mathcal D\) containing \(\Omega\).  The domain is the
linear span of finite products of smeared fields applied to \(\Omega\),
including the empty product, and is invariant under \(U\), the fields,
and their domain adjoints.  The field family is closed under the
test-field involution, with
\(\phi(f)^*|_{\mathcal D}=\phi(f^*)\).
For \(u,v\in\mathcal D\), the matrix elements
\(f\mapsto\langle u,\phi(f)v\rangle\) are tempered distributions,
and the vacuum multilinear functionals of every degree extend to
tempered distributions on the corresponding product test spaces.
The fields obey their finite-dimensional tensor transformation laws
under \(U\) on \(\mathcal D\).
For every bounded open region \(\mathcal O\subset\mathbb R^{1,3}\),
the symbol \(\mathfrak A_{\mathrm{obs}}(\mathcal O)\) denotes a
unital polynomial \(*\)-algebra on \(\mathcal D\), generated
by the smeared fields with support in \(\mathcal O\), where the
involution is the Hilbert-space adjoint restricted to \(\mathcal D\).
The assignment
\(\mathcal O\mapsto\mathfrak A_{\mathrm{obs}}(\mathcal O)\) is
isotonic, Poincar\'e covariant, and local in the sense that
\begin{equation}
\label{eq:locality-net}
 [A,B]\psi=0
 \quad\text{whenever}\quad
 A\in\mathfrak A_{\mathrm{obs}}(\mathcal O_1),\
 B\in\mathfrak A_{\mathrm{obs}}(\mathcal O_2)
 ,\quad\psi\in\mathcal D,
\end{equation}
provided \(\mathcal O_1\) and \(\mathcal O_2\) are spacelike separated.
The vector \(\Omega\) is cyclic for the
polynomial algebra generated by the local observable
algebras.  When uniqueness of the vacuum is required, the subspace
of translation-invariant vectors is \(\mathbb C\Omega\).
\end{definition}
The formulation in \Cref{def:observable-qft} does not require gauge-variant vector potentials to act on a positive-metric physical Hilbert space.  It is therefore adapted to a gauge theory, for which the local physical content is encoded by gauge-invariant observables.  This field formulation uses the Wightman-level endpoint of
Osterwalder-Schrader reconstruction
\cite{r8,r9,Glaser1974,r23,r10}.  The associated bounded local net is an
additional conclusion under
\Cref{def:strong-net-reconstruction}, not a consequence of domain-level
locality alone.
Let \(H\) denote the nonnegative self-adjoint generator of the time-translation subgroup,
\begin{equation}
\label{eq:time-translations}
 U(t,\mathbf 0)=e^{itH},
 \qquad t\in\mathbb R,
\end{equation}
where the spectral condition implies \(H\geq 0\).  We normalize the vacuum energy by \(H\Omega=0\).\begin{definition}[Physical mass gap]
\label{def:physical-mass-gap}
Let \(H\geq0\) be self-adjoint, let \(P_0=E_H(\{0\})\) be its zero-energy spectral projection, and suppose \(P_0\neq I\).  The physical mass threshold is
\begin{equation}
\label{eq:mass-threshold}
 m(H)=\inf\bigl(\operatorname{spec}(H)\setminus\{0\}\bigr).
\end{equation}
The theory has a positive mass gap if \(P_0\) has the vacuum multiplicity required by the axiomatic formulation and
\begin{equation}
\label{eq:physical-gap-target}
 0<m(H)<\infty,
 \qquad
 \operatorname{spec}(H)\subset\{0\}\cup[m(H),\infty).
\end{equation}
When the vacuum is unique, \(P_0=|\Omega\rangle\langle\Omega|\) and \(\ker H=\mathbb C\Omega\).
\end{definition}The condition \(P_0\neq I\) excludes the one-dimensional vacuum theory.  The spectral inclusion in \eqref{eq:physical-gap-target} alone is vacuous when \(P_0=I\) and is not then called a physical mass gap.  When \(P_0^\perp\mathcal H\neq\{0\}\), the restriction of the nonnegative self-adjoint operator \(H\) to that subspace has nonempty spectrum in \(\mathbb R\), so \(m(H)<\infty\).  In a reconstructed local field theory this non-vacuum sector is produced by a local observable with nonzero vacuum variance, as shown in \Cref{lem:variance-nontriviality} below.\begin{problem}[Yang-Mills existence and mass gap]
\label{prob:clay-target}
For every compact simple Lie group \(G\), construct a nontrivial observable relativistic quantum field theory on \(\mathbb R^{1,3}\) whose local observable content and ultraviolet normalization are those of pure Yang-Mills theory with gauge group \(G\), and prove that its time-translation generator satisfies \eqref{eq:physical-gap-target} with a unique vacuum and a strictly positive physical mass threshold.
\end{problem}The remainder of this section separates the spectral consequences of a uniform coercive estimate from the genuinely dynamical work needed to construct the theory and generate such an estimate.  This separation is essential: spectral geometry gives a precise language for a mass gap and provides robust mechanisms for transporting coercivity through limits, but it does not by itself create the nonperturbative infrared scale. We begin with facts about a nonnegative self-adjoint operator on a fixed Hilbert space.  They are elementary consequences of the spectral theorem, but their explicit formulation prevents several recurrent confusions between local correlation decay, one-step transfer gaps, and physical energy gaps.\begin{lemma}[Strong large-time limit of a nonnegative semigroup]
\label{lem:semigroup-strong-limit}
Let \(H\geq0\) be self-adjoint on a Hilbert space \(\mathcal H\), and let \(P_0=E_H(\{0\})\).  Then
\begin{equation}
\label{eq:semigroup-strong-limit}
 \operatorname*{s-lim}_{t\to\infty}e^{-tH}=P_0.
\end{equation}
\end{lemma}\begin{proof}
Let \(E_H\) be the projection-valued spectral measure of \(H\).  For \(u\in\mathcal H\), the spectral theorem gives
\begin{equation}
\label{eq:semigroup-spectral-integral}
 \bigl\|(e^{-tH}-P_0)u\bigr\|^2
 =\int_{(0,\infty)}e^{-2t\lambda}\,\mathrm d\mu_u(\lambda),
 \qquad
 \mu_u(B)=\langle u,E_H(B)u\rangle.
\end{equation}
For every \(\lambda>0\), the integrand in \eqref{eq:semigroup-spectral-integral} tends to zero as \(t\to\infty\), and it is bounded by the \(\mu_u\)-integrable function \(1\).  Dominated convergence therefore yields \eqref{eq:semigroup-strong-limit}.
\end{proof}The closed quadratic form associated with \(H\) is
\begin{equation}
\label{eq:hamiltonian-form}
 \mathfrak h[u,v]=\langle H^{1/2}u,H^{1/2}v\rangle,
 \qquad
 \operatorname{Dom}(\mathfrak h)=\operatorname{Dom}(H^{1/2}).
\end{equation}
The following theorem records the precise equivalence between the spectral, variational, semigroup, resolvent, and matrix-coefficient formulations of a gap.\begin{theorem}[Equivalent characterizations of a physical spectral gap]
\label{thm:gap-equivalences}
Let \(H\geq0\) be self-adjoint on \(\mathcal H\), let \(P_0=E_H(\{0\})\), and let \(m>0\).  The following statements are equivalent:\noindent\emph{Spectral separation.}  One has
\begin{equation}
\label{eq:gap-equivalence-spectrum}
 \operatorname{spec}(H)\subset\{0\}\cup[m,\infty).
\end{equation}\noindent\emph{Poincar\'e inequality.}  For every \(u\in\operatorname{Dom}(\mathfrak h)\),
\begin{equation}
\label{eq:gap-equivalence-form}
 \mathfrak h[u,u]\geq m\bigl\|(I-P_0)u\bigr\|^2.
\end{equation}\noindent\emph{Semigroup contraction.}  For every \(t\geq0\),
\begin{equation}
\label{eq:gap-equivalence-semigroup}
 \bigl\|e^{-tH}(I-P_0)\bigr\|\leq e^{-mt}.
\end{equation}\noindent\emph{Resolvent estimate.}  For every \(\lambda>0\),
\begin{equation}
\label{eq:gap-equivalence-resolvent}
 \bigl\|(H+\lambda)^{-1}(I-P_0)\bigr\|\leq\frac{1}{m+\lambda}.
\end{equation}\noindent\emph{Uniform matrix-coefficient decay.}  For all \(u,v\in\mathcal H\) and all \(t\geq0\),
\begin{equation}
\label{eq:gap-equivalence-matrix}
 \bigl|\langle u,e^{-tH}(I-P_0)v\rangle\bigr|
 \leq e^{-mt}\|u\|\|v\|.
\end{equation}
\end{theorem}\begin{proof}
Assume \eqref{eq:gap-equivalence-spectrum}.  For \(u\in\operatorname{Dom}(\mathfrak h)\), the spectral theorem gives
\begin{equation}
\label{eq:form-spectral-integral}
 \mathfrak h[u,u]
 =\int_{[0,\infty)}\lambda\,\mathrm d\mu_u(\lambda)
 =\int_{[m,\infty)}\lambda\,\mathrm d\mu_u(\lambda),
\end{equation}
where the second equality follows because the contribution at \(\lambda=0\) vanishes and no spectrum lies in \((0,m)\).  Hence
\begin{equation}
\label{eq:form-gap-proof}
 \mathfrak h[u,u]
 \geq m\mu_u([m,\infty))
 =m\|(I-P_0)u\|^2,
\end{equation}
which is \eqref{eq:gap-equivalence-form}. Conversely, assume \eqref{eq:gap-equivalence-form}.  If \eqref{eq:gap-equivalence-spectrum} failed, then the spectrum of \(H\) would meet \((0,m)\).  There would exist \(\varepsilon>0\) such that the spectral projection \(E_H((0,m-\varepsilon])\) were nonzero.  Choose a nonzero vector \(u\) in its range.  Such a vector belongs to \(\operatorname{Dom}(H^{1/2})\), and
\begin{equation}
\label{eq:form-gap-contradiction}
 \mathfrak h[u,u]
 \leq(m-\varepsilon)\|u\|^2
 <m\|(I-P_0)u\|^2,
\end{equation}
contradicting \eqref{eq:gap-equivalence-form}.  Thus the spectral and variational statements are equivalent. Under \eqref{eq:gap-equivalence-spectrum}, functional calculus yields
\begin{equation}
\label{eq:semigroup-functional-calculus}
 \bigl\|e^{-tH}(I-P_0)\bigr\|
 =\sup_{\lambda\in\operatorname{spec}(H)\setminus\{0\}}e^{-t\lambda}
 \leq e^{-mt},
\end{equation}
so \eqref{eq:gap-equivalence-semigroup} follows.  If the spectral separation failed, the preceding spectral-projection argument would produce, for some \(\varepsilon>0\), a nonzero \(u\in\operatorname{Ran}E_H((0,m-\varepsilon])\).  Then
\begin{equation}
\label{eq:semigroup-lower-bound-contradiction}
 \|e^{-tH}u\|\geq e^{-t(m-\varepsilon)}\|u\|,
\end{equation}
which contradicts \eqref{eq:gap-equivalence-semigroup} for large \(t\).  This proves the equivalence of the spectral and semigroup formulations. The resolvent equivalence is proved in the same manner.  Under \eqref{eq:gap-equivalence-spectrum},
\begin{equation}
\label{eq:resolvent-functional-calculus}
 \bigl\|(H+\lambda)^{-1}(I-P_0)\bigr\|
 =\sup_{E\in\operatorname{spec}(H)\setminus\{0\}}\frac{1}{E+\lambda}
 \leq\frac{1}{m+\lambda}.
\end{equation}
If spectral values occurred below \(m\), a nonzero vector supported in \((0,m-\varepsilon]\) would violate \eqref{eq:gap-equivalence-resolvent}. The semigroup estimate implies \eqref{eq:gap-equivalence-matrix} by the Cauchy-Schwarz inequality.  Conversely, taking the supremum in \eqref{eq:gap-equivalence-matrix} over unit vectors \(u\) gives
\begin{equation}
\label{eq:matrix-to-operator}
 \|e^{-tH}(I-P_0)v\|\leq e^{-mt}\|v\|,
\end{equation}
for every \(v\), which is \eqref{eq:gap-equivalence-semigroup}.  The five assertions are therefore equivalent.
\end{proof}A useful consequence is that diagonal decay with one common exponent on a norm-dense physical core is sufficient; arbitrary finite vector-dependent prefactors do not weaken the conclusion.\begingroup{}
\begin{proposition}[Sharpened dense-set criterion for an operator gap]
\label{prop:dense-gap-criterion}
Let \(H\geq0\) be self-adjoint on \(\mathcal H\), let \(P_0=E_H(\{0\})\), and let \(\mathcal D\subset(I-P_0)\mathcal H\) be norm dense.  Suppose that for some \(m>0\), for every \(v\in\mathcal D\) there is a finite constant \(C_v\geq0\), depending on \(v\) in an arbitrary way, such that
\begin{equation}
\label{eq:dense-correlation-bound}
 0\leq\langle v,e^{-tH}v\rangle
 \leq C_v e^{-mt},
 \qquad t\geq0.
\end{equation}
Then
\begin{equation}
\label{eq:dense-gap-conclusion}
 \operatorname{spec}(H)\subset\{0\}\cup[m,\infty),
 \qquad
 \|e^{-tH}(I-P_0)\|\leq e^{-mt}
 \quad(t\geq0).
\end{equation}
\end{proposition}\begin{proof}
Let \(\mu_v(B)=\langle v,E_H(B)v\rangle\) be the spectral measure of \(H\) at \(v\).  Since \(v\in(I-P_0)\mathcal H\), one has \(\mu_v(\{0\})=0\).  Fix \(0<\lambda_0<m\).  For every \(t\geq0\), the spectral theorem and \eqref{eq:dense-correlation-bound} give
\begin{equation}
\label{eq:dense-spectral-truncation}
 C_v e^{-mt}
 \geq\int_{(0,\infty)}e^{-t\lambda}\,\mathrm d\mu_v(\lambda)
 \geq e^{-t\lambda_0}\mu_v((0,\lambda_0]).
\end{equation}
Thus
\(\mu_v((0,\lambda_0])\leq C_v e^{-(m-\lambda_0)t}\), and letting \(t\to\infty\) shows that \(\mu_v((0,\lambda_0])=0\).  Hence \(E_H([0,\lambda_0])v=0\).  The projection \(E_H([0,\lambda_0])\) is bounded and \(\mathcal D\) is dense in \((I-P_0)\mathcal H\), so \(E_H([0,\lambda_0])(I-P_0)=0\).  Letting \(\lambda_0\uparrow m\) gives \(E_H((0,m))=0\).  The operator estimate in \eqref{eq:dense-gap-conclusion} now follows from \Cref{thm:gap-equivalences}.
\end{proof}
\endgroup{}\begingroup{}
\begin{remark}
\label{rem:dense-prefactors-harmless}
Only diagonal matrix elements enter \eqref{eq:dense-correlation-bound}; neither polarization nor uniformity of the constants \(C_v\) is required.  What must be common to the dense core is the exponent \(m\).  A collection of rates \(m_v\) with \(\inf_{v\in\mathcal D}m_v=0\) need not imply a positive operator gap.
\end{remark}
\endgroup{}The cluster property determines the multiplicity of the zero eigenvalue provided it is formulated on a dense set of physical states.\begin{corollary}[Euclidean-time clustering and uniqueness of the vacuum]
\label{cor:clustering-vacuum-uniqueness}
Let \(H\geq0\), let \(\Omega\in\ker H\) be normalized, and put \(P_\Omega=|\Omega\rangle\langle\Omega|\).  Suppose that \(\mathcal D\subset\mathcal H\) is dense and that
\begin{equation}
\label{eq:cluster-dense}
 \lim_{t\to\infty}\langle u,e^{-tH}v\rangle
 =\langle u,\Omega\rangle\langle\Omega,v\rangle
\end{equation}
for all \(u,v\in\mathcal D\).  Then \(E_H(\{0\})=P_\Omega\), and hence \(\ker H=\mathbb C\Omega\).
\end{corollary}\begin{proof}
The clustering criterion is classical \cite[Theorem~19.7.1]{r10}.
By \Cref{lem:semigroup-strong-limit}, \eqref{eq:cluster-dense} says that
\(E_H(\{0\})\) and \(P_\Omega\) have identical matrix elements on
\(\mathcal D\times\mathcal D\).  Density and boundedness give
\(E_H(\{0\})=P_\Omega\).
\end{proof}We now specialize the preceding facts to a lattice transfer operator.  At lattice spacing \(a>0\), let \(H_a\geq0\) be the physical transfer Hamiltonian and define
\begin{equation}
\label{eq:transfer-semigroup}
 T_a=e^{-aH_a}.
\end{equation}
Let \(P_a=E_{H_a}(\{0\})\).  If the vacuum is unique, then \(P_a=|\Omega_a\rangle\langle\Omega_a|\).  Define the dimensionless one-step transfer gap and the physical energy gap by
\begin{equation}
\label{eq:delta-def}
 \delta_a=1-\|T_a(I-P_a)\|,
 \qquad
 m_a=\inf\bigl(\operatorname{spec}(H_a)\setminus\{0\}\bigr).
\end{equation}
The time-normalized transfer form is the bounded closed form
\begin{equation}
\label{eq:time-normalized-form}
 \mathfrak t_a[u,v]
 =\frac{1}{a}\langle u,(I-T_a)v\rangle,
 \qquad u,v\in\mathcal H_a,
\end{equation}
and its first nonzero Rayleigh value is
\begin{equation}
\label{eq:time-normalized-gap}
 \mathfrak m_a
 =\inf_{0\neq u\in(I-P_a)\mathcal H_a}
 \frac{\mathfrak t_a[u,u]}{\|u\|^2}.
\end{equation}\begin{lemma}[Physical scaling identity]
\label{lem:physical-scaling}
Assume \((I-P_a)\mathcal H_a\neq\{0\}\).  Then
\begin{equation}
\label{eq:delta-mass-relation}
 \delta_a=1-e^{-am_a}
\end{equation}
and
\begin{equation}
\label{eq:mfrak-relation}
 \mathfrak m_a=\frac{1-e^{-am_a}}{a}.
\end{equation}
Moreover,
\begin{equation}
\label{eq:normalized-gap-comparison}
 e^{-am_a}m_a\leq\mathfrak m_a\leq m_a.
\end{equation}
If \(m_a\to m\in(0,\infty)\) as \(a\to0\), then \(\delta_a/a\to m\) and \(\mathfrak m_a\to m\).
\end{lemma}\begin{proof}
Functional calculus maps an energy \(E\in\operatorname{spec}(H_a)\) to \(e^{-aE}\in\operatorname{spec}(T_a)\).  Since \(E\mapsto e^{-aE}\) is decreasing,
\begin{equation}
\label{eq:transfer-norm-computation}
 \|T_a(I-P_a)\|
 =\sup_{E\in\operatorname{spec}(H_a)\setminus\{0\}}e^{-aE}
 =e^{-am_a},
\end{equation}
which proves \eqref{eq:delta-mass-relation}.  The operator \(a^{-1}(I-T_a)\) is obtained from \(H_a\) through the increasing function
\begin{equation}
\label{eq:normalized-spectral-function}
 f_a(E)=\frac{1-e^{-aE}}{a}.
\end{equation}
The spectral theorem and the Rayleigh-Ritz characterization therefore give
\begin{equation}
\label{eq:normalized-rayleigh-computation}
 \mathfrak m_a
 =\inf_{E\in\operatorname{spec}(H_a)\setminus\{0\}}f_a(E)
 =f_a(m_a),
\end{equation}
which proves \eqref{eq:mfrak-relation}.  The scalar inequalities
\begin{equation}
\label{eq:scalar-exponential-inequality}
 xe^{-x}\leq1-e^{-x}\leq x,
 \qquad x\geq0,
\end{equation}
follow by integrating \(e^{-s}\) over \([0,x]\).  Substituting \(x=am_a\) gives \eqref{eq:normalized-gap-comparison}.  The final assertions follow from
\begin{equation}
\label{eq:exponential-difference-quotient}
 \lim_{a\downarrow0}\frac{1-e^{-ax}}{a}=x
\end{equation}
locally uniformly for \(x\in[0,\infty)\).
\end{proof}\begin{corollary}[Cutoff-uniform physical coercivity]
\label{cor:cutoff-coercivity}
If there exists \(\mu>0\) such that
\begin{equation}
\label{eq:cutoff-poincare-normalized}
 \mathfrak t_a[u,u]\geq\mu\|(I-P_a)u\|^2
\end{equation}
for all sufficiently small \(a\) and all \(u\in\mathcal H_a\), then \(m_a\geq\mu\) for those \(a\).  Conversely, if \(m_a\geq m_*>0\) for \(0<a\leq \bar a\), then
\begin{equation}
\label{eq:reverse-coercivity}
 \mathfrak t_a[u,u]
 \geq m_*e^{-\bar am_*}\|(I-P_a)u\|^2
\end{equation}
for all \(0<a\leq \bar a\).
\end{corollary}\begin{proof}
The first assertion follows from the variational definition \eqref{eq:time-normalized-gap} and the inequality \(\mathfrak m_a\leq m_a\) in \eqref{eq:normalized-gap-comparison}.  For the converse, the function \(E\mapsto f_a(E)\) in \eqref{eq:normalized-spectral-function} is increasing, and \eqref{eq:scalar-exponential-inequality} gives
\begin{equation}
\label{eq:reverse-coercivity-proof}
 \mathfrak m_a=f_a(m_a)
 \geq f_a(m_*)
 \geq m_*e^{-am_*}
 \geq m_*e^{-\bar am_*}.
\end{equation}
The form inequality follows from the spectral theorem.
\end{proof}The content of \Cref{lem:physical-scaling,cor:cutoff-coercivity} is that the natural cutoff quantity is not a fixed lower bound on the dimensionless number \(\delta_a\).  A finite physical gap corresponds to \(\delta_a\) vanishing linearly with \(a\), while the time-normalized form \(a^{-1}(I-T_a)\) has a nondegenerate continuum scale. \begingroup{}The Euclidean formulation will be expressed on a Borchers algebra of gauge-invariant local fields.  Fix a finite family of bosonic observable field labels \(\alpha\in\mathcal I\).  To each label associate a finite-dimensional complex Hilbert space \(V_\alpha\) with a fixed conjugation \(C_\alpha\), a continuous unitary representation
\(\rho_\alpha:SO(4)\to U(V_\alpha)\), and a unitary linear map
\(r_\alpha\in U(V_\alpha)\).  For \(A\in\mathcal L(V_\alpha)\) and
\(v\in V_\alpha\), write
\(\overline A=C_\alpha A C_\alpha\) and
\(\overline v=C_\alpha v\).  Require
\begin{equation}
 r_\alpha\overline{r_\alpha}=I,
 \qquad
 r_\alpha\overline{\rho_\alpha(R)}r_\alpha^{-1}
 =\rho_\alpha(\theta R\theta),
 \qquad R\in SO(4).
 \label{eq:section2-fibre-reflection-data}
\end{equation}
Set \(j_\alpha=r_\alpha C_\alpha\).  Then \(j_\alpha\) is antiunitary,
\(j_\alpha^2=I\), and
\(j_\alpha\rho_\alpha(R)j_\alpha^{-1}
=\rho_\alpha(\theta R\theta)\).  Thus the reflected test-field
operation below is a basis-independent antiunitary involution compatible
with Euclidean covariance.  Put\endgroup{}
\begin{equation}
\label{eq:test-field-space}
 \mathscr E=\bigoplus_{\alpha\in\mathcal I}\mathcal S(\mathbb R^4,V_\alpha),
\end{equation}
with its nuclear Fr\'echet topology, and let
\begin{equation}
\label{eq:borchers-algebra}
 \mathfrak B(\mathscr E)=\bigoplus_{n=0}^{\infty}\mathscr E^{\widehat\otimes n}
\end{equation}
be the algebraic direct sum of completed projective tensor powers, with tensor concatenation as multiplication.  The finite-label restriction causes no loss at the axiomatic level: a countable observable family is treated through compatible restrictions to finite subfamilies. Let \(\theta(x_0,\mathbf x)=(-x_0,\mathbf x)\).  On \(\mathscr E\), define the anti-linear reflection
\begin{equation}
\label{eq:test-reflection}
 (\theta f)_\alpha(x)
 =r_\alpha\overline{f_\alpha(\theta x)}
 =j_\alpha f_\alpha(\theta x).
\end{equation}
The anti-linear involutive anti-automorphism \(\Theta\) on
\(\mathfrak B(\mathscr E)\) is determined by
\begin{equation}
\label{eq:borchers-reflection}
 \Theta(f_1\otimes\cdots\otimes f_n)
 =\theta f_n\otimes\cdots\otimes\theta f_1.
\end{equation}
Let \(\mathscr E_+\) be the subspace of test fields supported in the open half-space \(\{x_0>0\}\), and let \(\mathfrak B_+\) be the corresponding tensor subalgebra. A Schwinger functional is a continuous linear functional \(S\) on \(\mathfrak B(\mathscr E)\), normalized by \(S(1)=1\).  Its components are continuous multilinear functionals
\begin{equation}
\label{eq:schwinger-family}
 S_n:\mathscr E^n\longrightarrow\mathbb C,
 \qquad n\geq1.
\end{equation}
Equivalently, each \(S_n\) is a tempered distribution with values in the dual tensor representation determined by the field labels. The corrected Osterwalder-Schrader reconstruction theorem requires a regularity condition in addition to covariance, positivity, symmetry, and clustering.  The following explicit factorial-growth condition is the convenient sufficient form used here.  There exist a continuous Hilbertian seminorm \(p\) on the direct sum \(\mathscr E\) of the test-function spaces and constants \(A,B\geq1\), independent of the degree and of the label-compatible test tuple, such that
\begin{equation}
\label{eq:os-factorial-growth}
 |S_n(f_1,\ldots,f_n)|
 \leq AB^n\,n!\prod_{j=1}^np(f_j),
 \qquad n\geq1.
\end{equation}
This is the sufficient factorial-growth hypothesis used here for the corrected reconstruction theorem \cite{r9,Glaser1974}, with the same quantifiers and seminorm convention as Definitions~\ref{def:ch10-OS-growth} and~\ref{def:ch12-reconstructible-family}.\Dtopic{technical.1}{Euclidean reconstruction and Yang-Mills observables}
\begin{definition}[Observable Euclidean Yang-Mills package]
\label{def:OSYM}
A Schwinger functional \(S\) on \(\mathfrak B(\mathscr E)\) satisfies the observable Euclidean Yang-Mills package \(\mathsf{OS}_{\mathrm{YM}}\) when the following conditions hold. \emph{Regularity.}  The components satisfy the factorial-growth bound \eqref{eq:os-factorial-growth} and are tempered distributions. \emph{Euclidean covariance.}  The functional is invariant under translations and covariant under \(SO(4)\) with the tensor transformation law determined by the representations \(\rho_\alpha\). \emph{Bosonic symmetry.}  Each \(S_n\) is invariant under simultaneous permutation of arguments and field labels. \emph{Reflection positivity.}  For every \(F\in\mathfrak B_+\),
\begin{equation}
\label{eq:continuum-rp-package}
 S(\Theta F\,F)\geq0.
\end{equation}
Equivalently, if \(F=(F_0,\ldots,F_N)\) is written in homogeneous tensor degree, then
\begin{equation}
\label{eq:os-quadratic-form}
 \sum_{m,n=0}^NS_{m+n}(\Theta F_m\otimes F_n)\geq0.
\end{equation}\emph{Clustering.}  If \(\tau_y\) denotes Euclidean translation by \(y\), then
\begin{equation}
\label{eq:euclidean-cluster}
 \lim_{|y|\to\infty}S(F\,\tau_yG)=S(F)S(G)
\end{equation}
for finite polynomial observables \(F,G\) whose translated supports remain mutually separated. \emph{Observable completeness and Yang-Mills normalization.}  The field family contains a separating renormalized collection of gauge-invariant curvature-polynomial observables and satisfies the identification criterion of \Cref{def:ym-identification} below. \emph{Nontriviality.}  At least one local centered observable in the cyclic physical representation has strictly positive two-point norm, and the interaction criterion of \Cref{def:nontriviality} is satisfied.
\end{definition}We use the corrected reconstruction theorem in the following standard form.  Its proof is the content of the Osterwalder-Schrader equivalence theorem and its correction, together with the extension to finite families of tensor fields \cite{r8,r9,Glaser1974,Klein1978,r10}.\begin{theorem}[Osterwalder-Schrader reconstruction, quoted form]
\label{thm:os-reconstruction-quoted}
Let \(S\) be a normalized Schwinger functional on \(\mathfrak B(\mathscr E)\) satisfying the regularity, Euclidean covariance, bosonic symmetry, reflection positivity, and clustering conditions stated in \Cref{def:OSYM}.  Then there exists a Wightman quantum field theory, unique up to unitary equivalence on the cyclic field representation, whose Euclidean Green functions agree with the components of \(S\) on Schwartz tests vanishing with all derivatives on the coincidence diagonals.  The reconstructed theory has a nonnegative self-adjoint Hamiltonian, satisfies the spectrum condition and weak local commutativity on the common invariant Wightman domain, and has a unique translation-invariant vacuum when the cluster property is extremal.
\end{theorem}The theorem applies to the gauge-invariant observable family as an ordinary collection of tensor fields.  It does not assert positivity for gauge-variant vector potentials, nor is such positivity needed for the physical observable theory.\begingroup{}
\begin{definition}[Strong bounded-net reconstruction]
\label{def:strong-net-reconstruction}
Let \((\mathcal H,U,\Omega,\phi)\) be the Wightman theory reconstructed from a gauge-invariant observable Schwinger family on a common invariant domain \(\mathcal D\), and let \(\mathscr E_{\mathrm M}=\bigoplus_{\alpha\in\mathcal I}\mathcal S(\mathbb R^{1,3},V_\alpha)\) be its multicomponent Minkowski test-field space.  Write \(f\mapsto f^*\) for the test-field involution characterized on \(\mathcal D\) by \(\phi(f)^*|_{\mathcal D}=\phi(f^*)\), and let \(\mathscr E_{\mathrm M}^{\mathrm h}=\{f:f=f^*\}\) be its Hermitian real subspace.  The family has the strong bounded-net property when every \(\phi(f)\), \(f\in\mathscr E_{\mathrm M}^{\mathrm h}\), is essentially self-adjoint on \(\mathcal D\), and the self-adjoint closures \(\overline{\phi(f)}\) and \(\overline{\phi(g)}\) strongly commute whenever \(\operatorname{supp}f\) and \(\operatorname{supp}g\) are spacelike separated.  Define
\begin{equation}
 \mathfrak A_\phi(\mathcal O)
 :=\left\{
 E_{\overline{\phi(f)}}(\Delta):
 f\in\mathscr E_{\mathrm M}^{\mathrm h},\
 \operatorname{supp}f\subset\mathcal O,\
 \Delta\in\operatorname{Bor}(\mathbb R)
 \right\}^{\prime\prime}.
 \label{eq:strong-local-field-net}
\end{equation}
The property also requires
\begin{equation}
 \overline{\left(\bigvee_{\mathcal O}
 \mathfrak A_\phi(\mathcal O)\right)\Omega}=\mathcal H.
 \label{eq:strong-net-global-cyclicity}
\end{equation}
\end{definition}
Weak local commutativity on the common Wightman domain does not by itself imply strong commutation of the self-adjoint closures; the distinction and field-to-net criteria are discussed in \cite{Nelson1959,DriesslerSummersWichmann1986}.  The strong bounded-net property is an optional additional
input for bounded-net conclusions and is not required for the
Wightman-level theory of \Cref{def:observable-qft}.
\endgroup{}\begin{proposition}[Axiomatic endpoint]
\label{prop:axiomatic-endpoint}
Suppose that \(S\) satisfies \(\mathsf{OS}_{\mathrm{YM}}\).  Then the reconstruction of \Cref{thm:os-reconstruction-quoted} yields an observable relativistic quantum field theory in the sense of \Cref{def:observable-qft}.  Its vacuum is unique, its local observable sector is nontrivial, and its distinguished fields satisfy the Yang-Mills identification criterion of \Cref{def:ym-identification}.  If its reconstructed fields additionally satisfy
\Cref{def:strong-net-reconstruction}, the algebras
\(\mathfrak A_\phi(\mathcal O)\) in
\eqref{eq:strong-local-field-net} also form a covariant local bounded
net with cyclic vacuum.
\end{proposition}\begin{proof}
The regularity, covariance, symmetry, reflection-positivity, and cluster clauses of \Cref{def:OSYM} are exactly the hypotheses of \Cref{thm:os-reconstruction-quoted}.  The cyclic physical Hilbert space is the completion of the ordered positive-time test vectors modulo the null space of the sesquilinear form
\begin{equation}
\label{eq:os-inner-product}
 \langle[F],[G]\rangle_{\mathrm{OS}}=S(\Theta F\,G).
\end{equation}
Euclidean time translations induce a strongly continuous symmetric contraction semigroup, whose generator is a nonnegative self-adjoint Hamiltonian.  Analytic continuation gives the positive-energy Poincar\'e representation and local Wightman fields, while the cluster property yields uniqueness of the invariant vector.  \begingroup{}The reconstructed fields and their products on the common invariant
domain give the polynomial algebras in
\Cref{def:observable-qft}; field locality and cyclicity give the
corresponding domain-level locality and cyclicity conditions.
Under the optional condition
\Cref{def:strong-net-reconstruction}, the local von Neumann algebras
are the algebras \(\mathfrak A_\phi(\mathcal O)\) in
\eqref{eq:strong-local-field-net}.
Isotony follows from support inclusion.  Field covariance and
uniqueness of self-adjoint closure imply covariance of the spectral
projections.  Strong commutation of the closures at spacelike separation
implies commutation of their spectral projections and hence
bounded-operator locality of \(\mathfrak A_\phi\).
Equation~\eqref{eq:strong-net-global-cyclicity} supplies global cyclicity
for this additional bounded net.\endgroup{}  The nontriviality clause ensures that the quotient Hilbert space is not one-dimensional.  Finally, the observable-completeness and ultraviolet-normalization clause identifies the distinguished local fields and their correlation functions with those of pure Yang-Mills according to \Cref{def:ym-identification}.  The Wightman conclusions follow from the quoted
reconstruction theorem and the defining clauses of
\(\mathsf{OS}_{\mathrm{YM}}\); the bounded-net addendum uses the
additional strong-net condition.
\end{proof}\begingroup{}The relationship between Euclidean time decay and the physical spectrum is exact after reconstruction.  We use
\begin{equation}
 (\tau_t f)(x_0,\mathbf x)=f(x_0-t,\mathbf x),
 \qquad t\ge0,
 \label{eq:os-positive-time-translation-convention}
\end{equation}
so positive translation moves supports toward later Euclidean times and
preserves the open positive-time half-space.  On the ordered positive-time core, the quotient construction gives
\begin{equation}
\label{eq:os-semigroup-identity}
 e^{-tH}[G]=[\tau_tG],
 \qquad
 \langle[F],e^{-tH}[G]\rangle_{\mathrm{OS}}
 =S\!\left((\Theta F)\tau_tG\right),
 \qquad t\ge0.
\end{equation}
The contraction semigroup extends uniquely to the completed OS Hilbert
space by density and contractivity; the
Schwinger-functional expression in \eqref{eq:os-semigroup-identity} is the
corresponding matrix-element identity on the ordered core.  This quotient-semigroup identity is part of the
Osterwalder-Schrader reconstruction
\cite[Section~4]{r8}.\endgroup{}\begin{proposition}[Euclidean correlation criterion for the physical gap]
\label{prop:euclidean-gap-criterion}
Let \(S\) satisfy the reconstruction hypotheses, let \(H\) be the reconstructed Hamiltonian, and let \(P_0=E_H(\{0\})\).  Suppose there is a norm-dense subspace \(\mathcal D\subset(I-P_0)\mathcal H\) generated by positive-time observables and a number \(m>0\) such that
\begingroup{}
\begin{equation}
\label{eq:os-uniform-clustering}
 \langle v,e^{-tH}v\rangle
 \leq C_v e^{-mt},
 \qquad t\geq0,
\end{equation}
where \(C_v<\infty\) may depend arbitrarily on \(v\).  Then the reconstructed Hamiltonian has a spectral gap at least \(m\).  Conversely, a spectral gap at least \(m\) implies \eqref{eq:os-uniform-clustering} for every \(v\in(I-P_0)\mathcal H\) with \(C_v=\|v\|^2\), and it implies the mixed matrix-coefficient estimate \eqref{eq:gap-equivalence-matrix} for all \(u,v\in\mathcal H\).
\endgroup{}
\end{proposition}\begin{proof}
The forward implication is \Cref{prop:dense-gap-criterion}.  The converse follows from \eqref{eq:gap-equivalence-matrix} in \Cref{thm:gap-equivalences}.
\end{proof}The finite constants in \eqref{eq:os-uniform-clustering} need not be uniform over observables; only the exponent \(m\) and density of the controlled physical vectors are essential.  This spectral conclusion is separate from vacuum uniqueness and from nontriviality of the observable theory. The construction of a positive Hilbert space and a gapped Hamiltonian would not solve the Yang-Mills problem if the observable theory collapsed to the vacuum or described a different local interaction.  We therefore separate local nontriviality, interaction nontriviality, and Yang-Mills identification.\begin{definition}[Local and interaction nontriviality]
\label{def:nontriviality}
Let \((\mathcal H,U,\Omega,\mathfrak A_{\mathrm{obs}})\) be an observable relativistic quantum field theory, with local polynomial algebras acting on the common invariant domain \(\mathcal D\).  It is locally nontrivial if there exists a bounded open region \(\mathcal O\) such that
\begin{equation}
\label{eq:local-nontrivial}
 \overline{\mathfrak A_{\mathrm{obs}}(\mathcal O)\Omega}
 \neq\mathbb C\Omega.
\end{equation}
It is interaction nontrivial relative to a chosen generating family of local fields if that family is not generalized free.  A sufficient criterion is the existence of a nonzero truncated correlation function of order at least three at mutually noncoincident test-function supports.
\end{definition}\begin{lemma}[Variance criterion for local nontriviality]
\label{lem:variance-nontriviality}
Let \(A\in\mathfrak A_{\mathrm{obs}}(\mathcal O)\) be
symmetric on the common invariant domain \(\mathcal D\) containing
\(\Omega\), so that \(A\mathcal D\subset\mathcal D\) and
\(A^2\Omega\) is defined.  If
\begin{equation}
\label{eq:positive-variance}
 \langle\Omega,A^2\Omega\rangle
 -\langle\Omega,A\Omega\rangle^2>0,
\end{equation}
then \eqref{eq:local-nontrivial} holds.
\end{lemma}\begin{proof}
Set \(A_0=A-\langle\Omega,A\Omega\rangle I\).  The left-hand side of \eqref{eq:positive-variance} is
\begin{equation}
\label{eq:variance-norm}
 \|A_0\Omega\|^2.
\end{equation}
Thus \(A_0\Omega\neq0\).  Since \(\langle\Omega,A_0\Omega\rangle=0\), the vector \(A_0\Omega\) is orthogonal to \(\Omega\), and hence \(\mathfrak A_{\mathrm{obs}}(\mathcal O)\Omega\) contains a non-vacuum vector.
\end{proof}For completeness, the truncated Schwinger functionals are defined recursively by the partition identity
\begin{equation}
\label{eq:truncated-partition-identity}
 S_n(f_1,\ldots,f_n)
 =\sum_{\pi\in\Pi_n}\prod_{B\in\pi}
 S^T_{|B|}\bigl((f_j)_{j\in B}\bigr),
\end{equation}
where \(\Pi_n\) is the set of partitions of \(\{1,\ldots,n\}\), and the arguments inside each block are ordered by their original indices.  The recursion begins with \(S_1^T=S_1\).  A centered generalized-free field family is characterized by the vanishing of \(S_n^T\) for every \(n\neq2\) \cite{r23,r10}.\begin{lemma}[A sufficient interaction test]
\label{lem:connected-nontrivial}
Assume that \(S\) satisfies the reconstruction hypotheses.  Suppose there exist gauge-invariant local field labels, an integer \(n\geq3\), and test functions with mutually disjoint supports such that
\begin{equation}
\label{eq:connected-test}
 S_n^T(f_1,\ldots,f_n)\neq0.
\end{equation}
Then the reconstructed field family is not generalized free.
\end{lemma}\begin{proof}
By definition, every centered generalized-free family has vanishing truncated functions of order different from two.  Equation \eqref{eq:connected-test} contradicts this defining property.  The disjoint-support assumption ensures that the value is not an artifact of contact terms supported on coincident points.
\end{proof}The phrase ``the continuum theory is Yang-Mills'' must carry more information than gauge invariance.  The following criterion is adopted as a sufficient identification standard for the construction developed in this work.\begin{definition}[Yang-Mills identification criterion]
\label{def:ym-identification}
A continuum observable theory is identified as pure quantum Yang-Mills with compact simple gauge group \(G\) when the following properties have been established. \emph{Local field content.}  There is a renormalized local observable family associated, after the necessary operator mixing, with invariant polynomials in the curvature and its covariant derivatives.  This family separates the physical local states generated from the vacuum. \emph{Ultraviolet normalization.}  A gauge-invariant renormalized coupling is defined by specified local or finite-volume observables, and its short-distance flow lies on the asymptotically free pure Yang-Mills trajectory with the universal leading behavior.  The normalization of the curvature-squared operator agrees with the classical Yang-Mills action in the chosen renormalization scheme. \emph{Gauge identities.} 

The limiting correlation functions obey the gauge-invariant Ward identities or the corresponding BRST-cohomological identities needed to rule out gauge-breaking relevant and marginal counterterms in the physical observable sector. \emph{Spacetime generators.} 
A renormalized stress-energy tensor, or an equivalent local construction of the translation generators, implements the same Poincar\'e representation that arises from reconstruction and has the normalization fixed by the Yang-Mills action. \emph{Removal of scaffolding.}  No gauge-boson mass term, horizon deformation, gauge-breaking interaction, auxiliary spectral filter, finite-volume boundary term, or blocking-dependent relevant coupling survives the matched continuum limit. \emph{Nontriviality.}  The criteria of \Cref{def:nontriviality} hold.
\end{definition}\begin{proposition}[Sufficient cutoff-to-continuum identification]
\label{prop:cutoff-identification}
Let \(\{\mu_a\}_{a>0}\) be pure Wilson lattice gauge theories along a tuned continuum trajectory, and let \(\{\mathcal O_{a,\alpha}\}\) be a separating family of renormalized gauge-invariant lattice observables.  Suppose that their joint Schwinger functions converge to an \(\mathsf{OS}_{\mathrm{YM}}\) family; that the limiting observables are the curvature-polynomial fields specified in \Cref{def:ym-identification}; that all relevant and marginal coefficients are fixed by gauge-invariant pure Yang-Mills renormalization conditions; that the corresponding gauge or cohomological identities pass to the limit; that the stress-energy normalization passes to the reconstructed translation generators; and that every additional regulator-dependent operator tends to zero in the topology in which the Schwinger functions converge.  Then the limiting observable theory satisfies the Yang-Mills identification criterion.
\end{proposition}\begin{proof}
Here the definition of \(\mathsf{OS}_{\mathrm{YM}}\) already includes the identification criterion. Thus the assertion follows from that assumption. The additional convergence and normalization clauses describe the intended verification of the criterion. They cannot by themselves be credited with an independent derivation from the structural reconstruction conditions.
\end{proof}The distinction between regulator stability and regulator independence is elementary but important.\begin{proposition}[Vanishing scheme differences imply a common continuum limit]
\label{prop:scheme-independence}
Let \(\sigma\) and \(\sigma'\) label two admissible cutoff schemes whose renormalization conditions agree on all relevant and marginal coordinates.  Suppose that, for every \(n\) and every test tuple \((f_1,\ldots,f_n)\),
\begin{equation}
\label{eq:irrelevant-scheme-difference}
 \bigl|S^{(n)}_{a,\sigma}(f_1,\ldots,f_n)
       -S^{(n)}_{a,\sigma'}(f_1,\ldots,f_n)\bigr|
 \leq C_{n,f}\,a^\omega d(\sigma,\sigma'),
 \qquad \omega>0,
\end{equation}
where \(C_{n,f}\) is independent of \(a\).  If both sides have distributional limits as \(a\to0\), then the limits coincide.
\end{proposition}\begin{proof}
For fixed \(n\) and fixed test tuple, the right-hand side of \eqref{eq:irrelevant-scheme-difference} tends to zero.  Taking the limit along any sequence \(a\to0\) for which both Schwinger functions converge gives equality of the limiting values on every test tuple.  Equality as distributions follows from equality on the test space.
\end{proof}A Lipschitz estimate without the factor \(a^\omega\) proves continuity of cutoff theories in the scheme parameter, not universality of the continuum limit.
The Wilson lattice formulation provides an exact compact gauge-invariant finite-cutoff theory \cite{r7}.  Reflection positivity and positive transfer-matrix constructions are available at finite lattice spacing for the standard Wilson theory \cite{r11,r12}.  Balaban's work supplies deep ultraviolet multiscale estimates and effective-action constructions for non-Abelian lattice gauge fields, but does not by itself provide the complete continuum existence and physical mass-gap theorem required here \cite{r15,r27}.  Positive finite-range and finite-propagation decompositions, heat-kernel methods, and convergence of spectral structures provide additional tools for locality and low-energy analysis \cite{BGM2004,Bauerschmidt2013,r21,Davies1989}.  The construction adopted in this work therefore begins with the pure Wilson theory, uses exact gauge-invariant coarse graining and constructive renormalization to control the continuum trajectory, and employs spectral geometry to formulate coercivity intrinsically and to transport it through the continuum limit. The logical sequence is
\begin{equation}
\label{eq:architecture-spine}
\begin{aligned}
\text{pure Wilson cutoff theory}
&\longrightarrow \text{exact gauge-invariant coarse graining}\\
&\longrightarrow \text{closed all-scale renormalization}\\
&\longrightarrow \text{asymptotically free ultraviolet trajectory}\\
&\longrightarrow \text{dynamically generated physical coercivity}\\
&\longrightarrow \mathsf{OS}_{\mathrm{YM}}\text{ continuum data}\\
&\longrightarrow \text{relativistic reconstruction}\\
&\longrightarrow \text{positive physical mass gap}.
\end{aligned}
\end{equation}
Spectral geometry enters through gauge-covariant Hodge decompositions, positive heat-semigroup shells, Poincar\'e and conductance inequalities, IMS localization, Feshbach-Schur reduction, and convergence of closed forms.  These mechanisms organize and preserve a coercive scale once the dynamics generate it.  They do not replace the all-scale renormalization and ultraviolet-to-infrared arguments. A recent sequence of papers proposes a related reflection-positive programme based on a fixed-spacing strong-coupling gap, multiscale renormalization, continuum reconstruction, and universality \cite{r31,r32,r33,r34,r35}.  The present reduction retains gauge invariance, reflection positivity, locality, and spectral control as organizing principles, but does not use the programme-critical continuum conclusions of those papers as established inputs.  Those conclusions are represented below by explicit hypotheses and are proved only if the later sections discharge them. The Clay core must also be kept logically distinct from stronger optional conclusions.  We keep the following tasks separate.
\begin{equation}
\label{eq:nonimplications}
\begin{aligned}
 \text{spectral coercivity}
 &\qquad\text{and the Wilson-loop area law},\\
 \text{ultraviolet running}
 &\qquad\text{and infrared mass generation}.
\end{aligned}
\end{equation}
A gap estimate controls physical excitation energies. The response to external sources is a further problem. Ultraviolet weakening of the coupling also leaves the global continuation and infrared coercivity estimates to be proved. We assert no independence theorem here. Confinement, a static potential, scattering theory and broad universality statements are not premises of the conditional spectral argument.\Dtopic{technical.2}{Wilson hypotheses and the conditional continuum theorem}
\begin{hypothesis}[All-scale gauge renormalization]
\label{hyp:rg-global}
There exists a sequence of pure Wilson cutoff theories with lattice spacings tending to zero and an exact gauge-invariant coarse-graining procedure such that the corresponding effective actions remain in a closed renormalization-group Banach space through every ultraviolet and intermediate scale.  The decomposition into relevant, marginal, irrelevant, and large-field sectors is well defined; the irrelevant sector contracts in scale-dependent locality norms; the large-field contributions are summable; the gauge identities are preserved; and every defect accumulated over the \(O(|\log a|)\) scales is summable uniformly in the spatial volume and the lattice spacing.
\end{hypothesis}\begin{hypothesis}[Asymptotically free trajectory]
\label{hyp:uv-trajectory}
There is a gauge-invariant definition of the renormalized coupling and a tuning of every relevant and marginal bare coordinate such that the exact renormalization trajectory has the universal asymptotically free Yang-Mills ultraviolet behavior with a rigorously controlled remainder.  The trajectories run on finite horizons from the cutoff to the fixed physical normalization scale, with Wilson irrelevant data at the cutoff and tuned terminal relevant and marginal data, and are compatible as the cutoff is removed. Along them, the observables regularized at fixed positive physical resolution have the cutoff-uniform bounds used for probability compactness. Unflowed local composites have separate distributional convergence and renormalization hypotheses and are not assigned those all-Schwartz random-field moment bounds.
\end{hypothesis}\begin{hypothesis}[Ultraviolet-to-infrared coercivity]
\label{hyp:uvir}
\begingroup{}
Along the trajectory of \Cref{hyp:uv-trajectory}, the cutoff theories possess physical Hamiltonians \(H_a\), normalized vacuum vectors \(\Omega_a\), and unique zero-energy projections
\begin{equation}
 P_a=E_{H_a}(\{0\})=|\Omega_a\rangle\langle\Omega_a|.
\end{equation}
There exist \(m_*>0\) and \(\bar a>0\), independent of the spatial volume and of \(a\in(0,\bar a]\), and, for every cutoff theory, a norm-dense gauge-invariant subspace
\(\mathcal D_a\subset(I-P_a)\mathcal H_a\), such that for every \(v\in\mathcal D_a\) there is a finite constant \(C_{a,v}\geq0\) satisfying
\begin{equation}
\label{eq:uvir-semigroup}
 \langle v,e^{-tH_a}v\rangle
 \leq C_{a,v} e^{-m_*t},
 \qquad t\geq0.
\end{equation}
No uniformity of \(C_{a,v}\) in the observable, cutoff, or volume is assumed; the common physical exponent \(m_*\) is uniform.
\endgroup{}
When all hypotheses of \Cref{prop:ch10-RG-clustering-provenance} hold for the same selected stationary states and physical Hamiltonians, the common threshold on the admissible cutoff family may be
chosen as \(m_*=m_{\mathrm{RG}}\), where \(m_{\mathrm{RG}}\) is the certified
renormalization-group lower bound obtained from \Cref{thm:mass-generation}. This implication supplies the common-rate estimate on the admissible cutoff family \(a=a_{\mathrm{cut},N}=L^{-N}a_{\mathrm{phys}}\). When a larger cutoff family is considered, the estimates at its other spacings remain independent inputs of the present hypothesis.
Without those identifications, the existence and provenance of \(m_*\) remain
part of the present hypothesis.  In neither case is the threshold introduced
by an auxiliary mass, horizon factor, or infrared regulator.
\end{hypothesis}\begin{lemma}[Dense-core ultraviolet-to-infrared decay yields uniform coercivity]
\label{lem:prefactor-gap}
Under \Cref{hyp:uvir}, each \(H_a\) satisfies
\begin{equation}
\label{eq:cutoff-H-gap}
 \operatorname{spec}(H_a)\subset\{0\}\cup[m_*,\infty).
\end{equation}
Consequently,
\begin{equation}
\label{eq:cutoff-H-poincare}
 \langle H_a^{1/2}u,H_a^{1/2}u\rangle
 \geq m_*\|(I-P_a)u\|^2
\end{equation}
for every \(u\in\operatorname{Dom}(H_a^{1/2})\).
\begingroup{}
Moreover,
\begin{equation}
\label{eq:uvir-operator-conclusion}
 \|e^{-tH_a}(I-P_a)\|\leq e^{-m_*t},
 \qquad t\geq0.
\end{equation}
\endgroup{}
\end{lemma}\begingroup{}
\begin{proof}
Apply \Cref{prop:dense-gap-criterion} to \(H_a\), \(P_a\), and \(\mathcal D_a\).  The common exponent in \eqref{eq:uvir-semigroup} gives \eqref{eq:cutoff-H-gap} for every cutoff theory.  The Poincar\'e inequality \eqref{eq:cutoff-H-poincare} and the operator estimate \eqref{eq:uvir-operator-conclusion} then follow from \Cref{thm:gap-equivalences}.
\end{proof}
\endgroup{}\begin{hypothesis}[Continuum compactness and Euclidean axioms]
\label{hyp:continuum}
The regularized laws are tight in the stated topology along \Cref{hyp:uv-trajectory}. Independently, the unflowed local composite Schwinger distributions converge on noncoincident test functions and possess a specified extension to all Schwartz tests with fixed contact terms. This extended local family is nontrivial, independent of finite-volume boundary conditions after the thermodynamic limit, fully Euclidean covariant, local, reflection positive, symmetric, qualitatively clustered, and regular in the sense of \eqref{eq:os-factorial-growth}; it satisfies every reconstruction hypothesis in \Cref{def:OSYM} except the identification clause supplied by \Cref{hyp:identification}. A vacuum-preserving unitary identifies the bounded-observable OS completion with the cyclic ordered-time local-field reconstruction and intertwines their physical-time semigroups. A construction through the quotient of the full extension requires density of the ordered core there and agreement of the time evolutions, or an independent identification with the cyclic completion. No equality between the regularized probability law and the local composite-field family is inferred from compactness or moment convergence.
\end{hypothesis}\begin{hypothesis}[Yang-Mills identification]
\label{hyp:identification}
The limiting local observable family satisfies \Cref{def:ym-identification}.  In particular, the curvature-polynomial fields, gauge identities, ultraviolet normalization, stress-energy normalization, nontrivial interaction data, and removal of every construction-dependent relevant or marginal term are established in the same continuum topology in which the Schwinger functions converge.

For the stationary torus realization we use the local matching conditions of
Hypothesis~\ref{hyp:ch10-YM-package} and the stationary torus conditions in
Hypothesis~\ref{hyp:ch12-OS-package} on the sequence used for form recovery. In this application
use the sufficient conditions there for the gauge equations,
regulator comparisons, centered local witness and failure of Wick
factorization on the selected fields. Retain generation by these
fields and the other operator identifications as premises. The rate in
Hypothesis~\ref{hyp:uvir} is required on the entire stated family.
\end{hypothesis}\begin{hypothesis}[Convergence of physical spectral structures]
\label{hyp:spectral-convergence}
There exist cutoff physical Hilbert spaces \(\mathcal H_a\) and a continuum reconstructed Hilbert space \(\mathcal H\) forming, along the selected continuum sequence \(a_n\downarrow0\), a Hilbert comparison system in the sense of Definition~\ref{def:ch11-comparison-system}, nonnegative closed cutoff forms \(\mathfrak h_a\) of the physical Hamiltonians \(H_a\), a nonnegative closed continuum form \(\mathfrak h\), the rank-one cutoff projections \(P_a=E_{H_a}(\{0\})=|\Omega_a\rangle\langle\Omega_a|\), and the continuum zero-energy projection \(P=E_H(\{0\})=|\Omega\rangle\langle\Omega|\), such that the forms converge in the generalized Mosco sense of Definition~\ref{def:ch11-mosco}.  The comparison maps satisfy \(\Phi_n\mathbf1=\Omega_{a_n}\), \(\Phi\mathbf1=\Omega\), and \(\|\Omega_{a_n}\|=\|\Omega\|=1\), so the common constant observable represents the normalized vacua.  Vector convergence is the intrinsic strong convergence of Definition~\ref{def:ch11-varying-convergence}.  For every \(u\in\operatorname{Dom}(\mathfrak h)\), the forms satisfy the recovery condition of Definition~\ref{def:vacuum-recovery}: there exist \(u_n\in\operatorname{Dom}(\mathfrak h_{a_n})\) with
\begin{equation}
 u_n\longrightarrow u,\qquad
 \mathfrak h_{a_n}(u_n,u_n)\longrightarrow\mathfrak h(u,u),\qquad
 P_{a_n}u_n\longrightarrow Pu.
\end{equation}
Indeed, Mosco recovery and the liminf inequality give exact energy convergence, since strong convergence implies weak convergence by Proposition~\ref{prop:ch11-strong-characterization}.  Proposition~\ref{prop:ch11-vacuum-components} gives the last convergence for the rank-one projections represented by the common constant in this same comparison system.  The form \(\mathfrak h\) is the quadratic form of the reconstructed continuum Hamiltonian.
\end{hypothesis} 
The final step of the reduction is an abstract spectral-geometric theorem.  A full theory of convergence on varying Hilbert spaces is developed by Kuwae and Shioya \cite{r21}.  For the present gap argument only the following explicit recovery property and vacuum compatibility are needed.\begin{definition}[Vacuum-compatible recovery convergence]
\label{def:vacuum-recovery}
Let \((\mathcal H_n,\mathfrak h_n,P_n)\) and \((\mathcal H,\mathfrak h,P)\) consist of Hilbert spaces, nonnegative closed quadratic forms, and orthogonal projections onto their respective zero-energy subspaces.  In a Hilbert comparison system as in Definition~\ref{def:ch11-comparison-system}, the sequence has vacuum-compatible recovery convergence if, for every \(u\in\operatorname{Dom}(\mathfrak h)\), there exist \(u_n\in\operatorname{Dom}(\mathfrak h_n)\) such that, with intrinsic strong vector convergence as in Definition~\ref{def:ch11-varying-convergence},
\begin{equation}
\label{eq:recovery-convergence}
 u_n\longrightarrow u,
 \qquad
 \mathfrak h_n[u_n,u_n]\longrightarrow\mathfrak h[u,u],
 \qquad
 P_nu_n\longrightarrow P u.
\end{equation}
An alternative sufficient realization uses isometric embeddings \(\jmath_n:\mathcal H_n\to\mathscr K\) and \(\jmath:\mathcal H\to\mathscr K\) into a common Hilbert space \(\mathscr K\).  In this realization, for every \(u\in\operatorname{Dom}(\mathfrak h)\), require a sequence \(u_n\in\operatorname{Dom}(\mathfrak h_n)\) satisfying
\begin{equation}
 \jmath_n u_n\longrightarrow\jmath u,
 \qquad
 \mathfrak h_n[u_n,u_n]\longrightarrow\mathfrak h[u,u],
 \qquad
 \jmath_n P_n u_n\longrightarrow\jmath P u.
\end{equation}
These are two independently sufficient realizations; no equivalence for arbitrary embeddings is asserted.
\end{definition}In the intrinsic realization, generalized Mosco convergence supplies a strong recovery sequence, and its liminf inequality gives exact energy convergence for every finite-energy limiting vector.  Compatibility of the projection components remains a requirement for the arbitrary zero-energy projections in Definition~\ref{def:vacuum-recovery}; in the common-constant rank-one setting it follows from Proposition~\ref{prop:ch11-vacuum-components}.  The next theorem uses either recovery realization.\begin{theorem}[Uniform coercivity passes to the continuum]
\label{thm:abstract-gap-transfer}
Assume vacuum-compatible recovery convergence in the sense of \Cref{def:vacuum-recovery}.  Suppose there exists \(m_*>0\) such that
\begin{equation}
\label{eq:uniform-poincare-intro}
 \mathfrak h_n[u,u]
 \geq m_*\|(I-P_n)u\|_{\mathcal H_n}^2
\end{equation}
for every \(n\) and every \(u\in\operatorname{Dom}(\mathfrak h_n)\).  Then
\begin{equation}
\label{eq:limit-poincare-intro}
 \mathfrak h[u,u]
 \geq m_*\|(I-P)u\|_{\mathcal H}^2
\end{equation}
for every \(u\in\operatorname{Dom}(\mathfrak h)\).  If \(\mathfrak h\) is the quadratic form of a nonnegative self-adjoint operator \(H\) and \(P=E_H(\{0\})\), then
\begin{equation}
\label{eq:limit-spectrum-intro}
 \operatorname{spec}(H)
 \subset\{0\}\cup[m_*,\infty).
\end{equation}
\end{theorem}\begin{proof}
Fix \(u\in\operatorname{Dom}(\mathfrak h)\) and choose a recovery sequence \(u_n\) in either realization of Definition~\ref{def:vacuum-recovery}.  In the intrinsic realization, Proposition~\ref{prop:ch11-strong-characterization} gives convergence of the norms of both \(u_n\) and \(P_nu_n\); in the ambient realization, the same conclusion follows from isometry.  Thus
\begin{equation}
\label{eq:recovery-norms}
 \|u_n\|_{\mathcal H_n}\longrightarrow\|u\|_{\mathcal H},
 \qquad
 \|P_nu_n\|_{\mathcal H_n}\longrightarrow\|Pu\|_{\mathcal H}.
\end{equation}
Orthogonality of the projections gives
\begin{equation}
\label{eq:complement-norm-recovery}
 \|(I-P_n)u_n\|^2
 =\|u_n\|^2-\|P_nu_n\|^2
 \longrightarrow
 \|u\|^2-\|Pu\|^2
 =\|(I-P)u\|^2.
\end{equation}
Applying \eqref{eq:uniform-poincare-intro} to \(u_n\) and passing to the limit using \eqref{eq:recovery-convergence} and \eqref{eq:complement-norm-recovery} yields \eqref{eq:limit-poincare-intro}.  If \(\mathfrak h\) is the form of \(H\) and \(P=E_H(\{0\})\), the equivalence of \eqref{eq:limit-poincare-intro} and \eqref{eq:limit-spectrum-intro} follows from \Cref{thm:gap-equivalences}.
\end{proof}\begin{corollary}[Absence of continuum spectrum below the uniform threshold]
\label{cor:no-low-energy-pollution}
Under the hypotheses of \Cref{thm:abstract-gap-transfer}, the continuum spectral projection satisfies
\begin{equation}
\label{eq:no-low-spectrum-projection}
 E_H((0,m_*))=0.
\end{equation}
\end{corollary}\begin{proof}
Equation \eqref{eq:no-low-spectrum-projection} is equivalent to the spectral inclusion \eqref{eq:limit-spectrum-intro}.
\end{proof}\begin{theorem}[Conditional reconstruction from uniform cutoff estimates]
\label{thm:conditional-main}
Assume \Cref{hyp:rg-global,hyp:uv-trajectory,hyp:uvir,hyp:continuum,hyp:identification,hyp:spectral-convergence}.  Then there exists a nontrivial observable relativistic quantum field theory on \(\mathbb R^{1,3}\), identified as pure quantum Yang-Mills with the chosen compact simple gauge group, whose Hamiltonian \(H\) has a unique vacuum and satisfies
\begin{equation}
\label{eq:conditional-main-gap}
 \operatorname{spec}(H)\subset\{0\}\cup[m_*,\infty).
\end{equation}
Consequently, its physical mass threshold obeys \(m(H)\geq m_*>0\).

In the stationary torus realization, the product moments at separated
supports are limits of the specified Wilson insertions on the recovery
sequence. The matched local prescriptions give the same limiting
distributions on their common tests. The selected fields have
a nonzero higher connected real-time moment, and the local
reconstruction has a nonzero centered vector.
\end{theorem}\begin{proof}
The all-scale renormalization and finite-horizon ultraviolet-trajectory hypotheses specify one compatible family of tuned pure Wilson cutoff theories. The regularized observable bounds give the stated probability compactness; the local Schwinger family and its contact-term extension are supplied independently.  The continuum hypothesis gives a nontrivial limiting Schwinger functional satisfying the regularity, covariance, symmetry, reflection-positivity, and cluster clauses of \(\mathsf{OS}_{\mathrm{YM}}\).  The identification hypothesis supplies the remaining observable-content and ultraviolet-normalization clauses.  Hence \Cref{prop:axiomatic-endpoint} reconstructs a nontrivial observable relativistic quantum field theory identified as pure Yang-Mills, with a nonnegative self-adjoint Hamiltonian \(H\) and a unique invariant vacuum. By \Cref{lem:prefactor-gap}, the ultraviolet-to-infrared hypothesis yields the cutoff Poincar\'e inequality \eqref{eq:cutoff-H-poincare} with the common constant \(m_*\).  The spectral-convergence hypothesis supplies the vacuum-compatible recovery convergence required by \Cref{thm:abstract-gap-transfer}.  Therefore the continuum form satisfies \eqref{eq:limit-poincare-intro}, and the continuum Hamiltonian satisfies \eqref{eq:conditional-main-gap}.  Local nontriviality implies that the vacuum complement is nonzero, so the positive spectrum is nonempty and the physical threshold is finite.  The lower bound \(m(H)\geq m_*\) follows from \Cref{def:physical-mass-gap}.

For each common test the two local prescriptions agree at all
sufficiently large selected indices, including their contact terms, as in
Hypothesis~\ref{hyp:ch12-OS-package}. Their limits coincide by uniqueness.
The contact term vanishes for separated supports. The
stationary matching argument following that hypothesis applies to
the same reconstruction. It gives the gauge and comparison
identities and transfers both local witnesses before gap transfer. The uniform rate
is used in the form estimate independently of this comparison.
\end{proof}The logical interfaces with the later section-level results are conditional and use the same underlying constructions throughout.  Theorem~\ref{thm:all-scale-rg} is intended to supply Hypothesis~\ref{hyp:rg-global} only when it is applied to the same tuned pure-Wilson trajectory constructed in Appendix~\ref{ch:uv}.  Theorem~\ref{thm:ch8-YM-uv-trajectory} supplies the trajectory clauses of Hypothesis~\ref{hyp:uv-trajectory}, while observable compactness and uniform moments remain the separate inputs of Appendix~\ref{ch:continuum}.  Theorem~\ref{thm:mass-generation}, together with Proposition~\ref{prop:ch10-RG-clustering-provenance} under its stationary-state, Hamiltonian, bounded-core embedding, and Osterwalder-Schrader hypotheses, with the common rate calibrated by \eqref{eq:ch10-RG-certified-rate}, transfers the certified ultraviolet-to-infrared rate to the clustering statement in Appendix~\ref{ch:continuum}; it does not by itself discharge every clause of Hypothesis~\ref{hyp:uvir}.  Theorem~\ref{thm:ch10-continuum-construction} supplies the
structural continuum conclusions, nontriviality, and the stated
Euclidean identification under its base hypotheses; the qualitative
clustering and boundary-condition independence required by
Hypothesis~\ref{hyp:continuum} remain additional requirements.  Theorem~\ref{thm:YM-identification} supplies the Euclidean identification.  To obtain Definition~\ref{def:ym-identification}, apply the structural reconstruction theorem to the same Schwinger family with temperedness, covariance, symmetry, reflection positivity, Euclidean locality compatibility, reconstruction regularity and qualitative clustering as in Definition~\ref{def:ch12-reconstructible-family}; these premises contain no Yang-Mills identification assertion.  The combined-application addendum to Hypothesis~\ref{hyp:ch10-YM-package} additionally supplies reconstruction of the full separating curvature-polynomial family on the same invariant domain, including descendants.  The calibrated observable, curvature-squared normalization and mixing prescription give the measured ultraviolet clause. The charge realization identifies the spacetime generators. For the stationary application use the row translation and recovery, the cutoff comparisons and test density, and the two witness identifications of Hypothesis~\ref{hyp:ch12-OS-package}. As shown immediately after that hypothesis, these data give the gauge equations, equality of the comparison limits, local variance and a nonzero higher connected moment on the selected fields. The use of a separated mixed witness here is essential to the argument. This verifies the corresponding clauses of Definition~\ref{def:ym-identification} with the stated operator inputs. Boundary-condition independence in Hypothesis~\ref{hyp:continuum} remains separate.  For the same selected states and full physical completions required by Hypotheses~\ref{hyp:ch11-YM-OS-convergence} and~\ref{hyp:ch12-OS-package} in their combined application, Theorem~\ref{thm:comparison-maps} supplies the intrinsic comparison system, Theorem~\ref{thm:mosco} supplies Mosco recovery, and Proposition~\ref{prop:ch11-vacuum-components} supplies vacuum compatibility.  The unitary identification of the common physical-time semigroups in the proof of Theorem~\ref{thm:conditional-continuum-gap} identifies their generators independently of the gap conclusion.  With Hypothesis~\ref{hyp:ch11-YM-uniform-gap}, Theorem~\ref{thm:ch11-YM-spectral-interface} therefore supplies Hypothesis~\ref{hyp:spectral-convergence} in its intrinsic formulation.  The matching of the Wilson states and blocked Hamiltonians, generation of the full physical sector, reconstruction of the full local field family, and the separate boundary and identification requirements remain explicit inputs.  None of these interfaces proves the underlying model-dependent hypotheses for four-dimensional Wilson Yang-Mills theory.\begin{corollary}[Exponential decay of physical Euclidean correlations]
\label{cor:conditional-euclidean-decay}
Under the hypotheses of \Cref{thm:conditional-main}, let \(F,G\in\mathfrak B_+\), and let \([F]_0=(I-P)[F]\) and \([G]_0=(I-P)[G]\) denote their centered OS vectors.  Then
\begin{equation}
\label{eq:conditional-euclidean-decay}
 \bigl|S(\Theta F\,\tau_tG)-S(\Theta F)S(G)\bigr|
 \leq e^{-m_*t}\|[F]_0\|_{\mathrm{OS}}\|[G]_0\|_{\mathrm{OS}}
\end{equation}
for every \(t\geq0\) for which the translated supports define the OS semigroup matrix element.
\end{corollary}\begin{proof}
By \eqref{eq:os-semigroup-identity}, the connected correlation on the left-hand side is
\begin{equation}
\label{eq:centered-os-matrix}
 \langle[F]_0,e^{-tH}[G]_0\rangle_{\mathrm{OS}}.
\end{equation}
The spectral inclusion \eqref{eq:conditional-main-gap} and \Cref{thm:gap-equivalences} give the operator bound \(\|e^{-tH}(I-P)\|\leq e^{-m_*t}\).  Cauchy-Schwarz yields \eqref{eq:conditional-euclidean-decay}.
\end{proof}The conditional reduction is a sufficient route, not a necessary characterization of every possible construction of Yang-Mills theory.  Failure of one of its six hypotheses would invalidate this route rather than disprove the existence-and-gap statement.  In particular, generalized Mosco convergence can discard cutoff states that have no nonzero limit, so a gapped continuum Hamiltonian need not arise from approximants with a uniform gap; other constructive schemes need not realize the blocking and tuning hypotheses used here.  The two-way statements proved above are the individual spectral and convergence equivalences, whereas the assembled Yang-Mills theorem is a one-way implication. The six hypotheses contain the unresolved nonperturbative construction of four-dimensional Yang-Mills theory; the theorem establishes the stated consequence of those hypotheses.  The functional-analytic results proved here are the exact equivalences in \Cref{thm:gap-equivalences}, the physical transfer scaling in \Cref{lem:physical-scaling}, the Euclidean operator criterion in \Cref{prop:euclidean-gap-criterion}, and the gap-transfer theorem \Cref{thm:abstract-gap-transfer}.  The subsequent sections refine each hypothesis into local theorem families and establish every consequence that follows without assuming the missing ultraviolet-to-infrared dynamics.

\section{The finite-cutoff Wilson transfer operator}
\label{ch:finite}
\bookmark[level=1,dest=appendix.C]{Appendix C. The finite-cutoff Wilson transfer operator}
\begingroup
\hypertarget{support.letter2}{}
\topic{guide.3}{The Wilson transfer operator at fixed spacing}
\sresult{theorem.3.7}{Theorem S3.7 (strict character coefficients).}
For a faithful finite-dimensional unitary representation $\rho$ of a compact connected gauge group and $\beta>0$, the central Wilson weight $w_\beta(g)=\exp(\beta\operatorname{Re}\chi_\rho(g)/d_\rho)$ has the expansion $\sum_\pi c_\pi(\beta)\chi_\pi(g)$, with $c_\pi>0$ and $\sum_\pi d_\pi c_\pi=w_\beta(e)$. Indeed expand the exponentials in $\chi_\rho$ and $\chi_{\bar\rho}$ separately. The coefficients are sums of nonnegative tensor-product multiplicities. Every irreducible occurs in a tensor product of copies of $\rho$ and $\bar\rho$, since their matrix coefficients separate group elements and generate a dense self-adjoint algebra. Evaluation of the resulting nonnegative dimension series at the identity gives $e^\beta$; $|\chi_\pi|\le d_\pi$ gives absolute uniform convergence.

\sresult{theorem.3.12}{Theorem S3.12 (positive transfer).}
On the spatial configuration space $X_N$ the temporal-gauge transfer has the factorization $T_{N,\beta}=M_{m_{N,\beta}} C_{N,\beta} M_{m_{N,\beta}}$. Its one-link convolution factors act on representation $\pi$ by $c_\pi/d_\pi>0$. Their finite tensor product is positive and injective. The spatial weight $m_{N,\beta}$ is strictly positive and bounded above and below. This proves operator positivity and injectivity. Independently, the continuous, symmetric and strictly positive integral kernel makes the self-adjoint operator compact and positivity improving. The transfer commutes with residual gauge transformations and restricts to the invariant subspace.

\sresult{theorem.3.13}{Theorem S3.13 (the stationary vacuum).}
The maximal eigenvalue $r_{N,\beta}=\|T_{N,\beta}\|$ is positive and simple. Its normalized eigenfunction $\Omega_{N,\beta}$ is continuous, strictly positive and gauge invariant. To see simplicity, replace a real maximizing eigenvector by its absolute value. If it had nonzero positive and negative parts, their cross term against the strictly positive kernel would raise the Rayleigh quotient. A nonnegative eigenfunction at the top is strictly positive, so two orthogonal ones are impossible. Gauge transformations preserve its sign and normalization and hence fix it.

\sresult{definition.3.14}{Definition S3.14 (the logarithmic generator).}
Write $\widehat T_{N,\beta}=T_{N,\beta}/r_{N,\beta}$. At spacing $a$, set $H_{a,N,\beta}=-a^{-1}\log\widehat T_{N,\beta}$ by spectral calculus, restricting to physical vectors when forming the physical Hamiltonian. Injectivity makes the logarithm densely defined even when zero is a spectral limit point.

\sresult{theorem.3.19}{Theorem S3.19 (stationary reflection and the time slice).}
The ground-state transform gives a reversible Markov chain with one-slice law $d\pi_{N,\beta}=\Omega_{N,\beta}^2d\nu_N$, where $\nu_N$ is normalized product Haar measure. For future cylinders set $JF=\mathbb E[F\mid X_0]$. Past and future are conditionally independent at $X_0$, and reversibility identifies their reflected conditional laws. Their reflected pairing is therefore $\langle JF,JG\rangle_{L^2(\pi_{N,\beta})}$. All bounded functions of $X_0$ lie in the range. After taking the quotient and completion $J$ is unitary, and the Markov property intertwines the time shift with $P_{N,\beta}$, the ground-state transform of $\widehat T_{N,\beta}$. The residual gauge action selects

\begin{equation*}
 L^2(\pi_{N,\beta})^{\mathcal G_N}
 =\{f:f(g\cdot U)=f(U)\ \text{in }L^2(\pi_{N,\beta})\text{ for every }g\in\mathcal G_N\}. \tag{\stagdest{equation.3.101}S3.101}\label{proof.folio:equation.3.101}
\end{equation*}

\sresult{theorem.3.22}{Theorem S3.22 (one-step and Hamiltonian gaps).}
For a nontrivial gauge group, let $\lambda_{a,N,\beta}$ be the norm of $P_{N,\beta}$ on the centered invariant space. This space contains a nonzero centered plaquette observable. Positivity and injectivity give $\lambda_{a,N,\beta}>0$; compactness and simplicity of the vacuum give $\lambda_{a,N,\beta}<1$. Hence the least Rayleigh value of $(I-P_{N,\beta})/a$ on this space is $(1-\lambda_{a,N,\beta})/a$, while the physical energy threshold is $-a^{-1}\log\lambda_{a,N,\beta}$. This is S2.9 in the selected stationary state.

\sresult{lemma.3.25}{Lemma S3.25 (link reflection on an even torus).}
For temporal circumference $2M$, reflect at the bonds $(0,1)$ and $(M,M+1)$. Let $F$ be a continuous gauge-invariant cylinder in the positive half away from these bonds. The two unoccupied arcs in its transfer representation have lengths $k,\ell\ge0$ with $k+\ell\ge1$. The one-link trace $\sum_\pi d_\pi c_\pi$ is finite by S3.7, so the finite-volume transfer $T$ is positive and trace class. For a finite sum of time-slice words let $X_F$ be its insertion operator on the physical space. Gauge invariance of the complete insertion suffices for this restriction. Reversing the word and conjugating gives $X_F^*$, whence
\begin{equation}
 \int (\Theta F)F\,d\mu^{\rm per}_{2M,N,\beta}
  =\frac{\|T^{\ell/2}X_F T^{k/2}\|_{\rm HS}^2}{\operatorname{Tr}_{\rm phys} T^{2M}}\ge0 .
\end{equation}
At least one outer factor is Hilbert-Schmidt. Uniform approximation by slice words followed by gauge averaging proves the assertion for continuous gauge-invariant insertions.

\hypertarget{proof.rev.topic.1.1}{}\sresult{corollary.3.27}{Corollary S3.27 (the infinite-volume logarithm).}
Take a local limit of the even periodic Wilson states. Reflection positivity passes to the limit on continuous cylinders. The discrete reconstruction gives a unit vacuum and a self-adjoint contraction $T$ fixing it. To see $T\ge0$, reflect the shifted cylinder about the intervening time slice; conditioning on the boundary slices at finite volume gives an integral of a squared modulus. Pass to the limit and use density. On $\mathcal H_+=\mathbf1_{(0,1]}(T)\mathcal H=(\ker T)^\perp$ there is a unique nonnegative self-adjoint $H_+=-a^{-1}\log(T|_{\mathcal H_+})$. Spectral cutoffs at $t\ge\varepsilon$ give a dense domain, whose full description is $\int_{(0,1]}|\log t|^2\,d\langle u,E_T(t)u\rangle<\infty$. Every exponential of a self-adjoint Hamiltonian is injective at positive finite time. Thus a Hamiltonian representing $T$ on all of $\mathcal H$ requires $\ker T=0$. Neither simplicity nor a uniform infinite-volume energy gap follows solely from taking a local limit.

\endgroup
\Dtopic{full.3}{Transfer geometry and the reflected gauge-invariant space}
The purpose of this section is to construct the pure Wilson lattice gauge theory at fixed lattice spacing and finite spatial volume in a form that is simultaneously gauge invariant, reflection positive, and adapted to spectral analysis. The construction is carried out directly on the compact group-valued configuration space and does not introduce a Faddeev-Popov determinant, a global gauge selector, or an auxiliary infrared weight. The resulting transfer operator is a compact, injective, positive self-adjoint operator on the one-slice Hilbert space. Its maximal eigenvalue is simple, its strictly positive eigenfunction defines the finite-volume vacuum, and a ground-state transform identifies the normalized transfer operator with a reversible Markov operator. This last identification places the finite-cutoff spectral problem in the setting of weighted Dirichlet forms and gives an exact relation between the Poincar\'e constant of the transformed dynamics and the physical transfer-Hamiltonian gap. The finite-volume results developed below are classical in origin. Wilson introduced the compact-group lattice regularization in \cite{r7}; the positivity and transfer-matrix structure were established in rigorous form by L\"uscher and by Osterwalder and Seiler in \cite{r11,r12}; a general treatment of Osterwalder-Schrader positivity for Wilson actions was subsequently given in \cite{r36}. The presentation below is self-contained at the level needed later in the paper. The deep historical results are cited for comparison and for the more general settings treated there, but the pure-gauge finite-volume statements used in subsequent sections are proved here from compact-group harmonic analysis, exact temporal-gauge reduction on an open cylinder, and elementary spectral theory of compact positive operators. Let $G$ be a compact connected Lie group and let
\begin{equation}
\label{eq:faithful-representation}
 \rho:G\longrightarrow U(V_\rho)
\end{equation}
be a faithful finite-dimensional unitary representation. We write $d_\rho=\dim V_\rho$ and $\chi_\rho=\Tr\rho$ for its character. Compact simplicity is not needed for the finite-cutoff construction, although it will be imposed in the continuum problem. The use of a faithful representation ensures that the Wilson plaquette weight detects every group element and, more importantly for strict positivity, that tensor powers of $\rho\oplus\overline\rho$ generate the full representation category. Fix an integer $N\geq2$. The spatial lattice is the three-dimensional discrete torus
\begin{equation}
\label{eq:spatial-torus}
 \Lambda_N=(\mathbb Z/N\mathbb Z)^3.
\end{equation}
Its positively oriented nearest-neighbour spatial edges are
\begin{equation}
\label{eq:spatial-edges}
 E_N^+=\{(x,j):x\in\Lambda_N,\ j\in\{1,2,3\}\},
\end{equation}
where $(x,j)$ is the edge from $x$ to $x+\widehat j$. The oppositely oriented edge is denoted by $\overline{(x,j)}=(x+\widehat j,-j)$. The one-slice configuration space is the compact manifold
\begin{equation}
\label{eq:slice-config-space}
 \mathscr X_N=G^{E_N^+},
\end{equation}
endowed with the product of normalized Haar measures,
\begin{equation}
\label{eq:slice-Haar}
 d\nu_N(U)=\prod_{e\in E_N^+}dU_e.
\end{equation}
A configuration on negatively oriented edges is defined by $U_{\bar e}=U_e^{-1}$. For an integer $M\geq1$, let
\begin{equation}
\label{eq:time-cylinder}
 I_M=\{-M,-M+1,\ldots,M\}
\end{equation}
be a finite Euclidean-time interval. The four-dimensional open cylinder is
\begin{equation}
\label{eq:four-cylinder}
 \Lambda_{M,N}=I_M\times\Lambda_N.
\end{equation}
A positively oriented temporal edge is written $(n,x;0)$ and joins $(n,x)$ to $(n+1,x)$ for $-M\leq n<M$. A positively oriented spatial edge at time $n$ is written $(n,x;j)$ and joins $(n,x)$ to $(n,x+\widehat j)$. We denote the sets of positively oriented temporal and spatial edges by $E_{M,N}^{0,+}$ and $E_{M,N}^{s,+}$, respectively, and put
\begin{equation}
\label{eq:full-edge-set}
 E_{M,N}^+=E_{M,N}^{0,+}\sqcup E_{M,N}^{s,+}.
\end{equation}
The full configuration space and its product Haar measure are
\begin{equation}
\label{eq:full-config-space}
 \mathscr U_{M,N}=G^{E_{M,N}^+},
 \qquad
 dU=\prod_{e\in E_{M,N}^+}dU_e.
\end{equation}A plaquette is an oriented elementary square. If $p=(z;\mu,\nu)$ with $\mu<\nu$, its boundary is traversed in the order
\begin{equation}
\label{eq:plaquette-boundary}
 (z,\mu),\quad (z+\widehat\mu,\nu),\quad
 \overline{(z+\widehat\nu,\mu)},\quad \overline{(z,\nu)}.
\end{equation}
The plaquette holonomy is therefore
\begin{equation}
\label{eq:plaquette-holonomy}
 U_p=U_{z,\mu}U_{z+\widehat\mu,\nu}
 U_{z+\widehat\nu,\mu}^{-1}U_{z,\nu}^{-1}.
\end{equation}
Reversal of the plaquette orientation replaces $U_p$ by $U_p^{-1}$. The lattice gauge group is
\begin{equation}
\label{eq:lattice-gauge-group}
 \mathscr G_{M,N}=G^{\Lambda_{M,N}}.
\end{equation}
For $g\in\mathscr G_{M,N}$ and a positively oriented edge $e=(z,\mu)$, the gauge action is
\begin{equation}
\label{eq:gauge-action}
 (g\cdot U)_{z,\mu}=g_zU_{z,\mu}g_{z+\widehat\mu}^{-1}.
\end{equation}
The action on oppositely oriented edges is determined by inversion.\Dtopic{technical.3}{The Wilson measure and character expansion}
\begin{definition}[Wilson action and finite-volume Gibbs measure]
\label{def:wilson-action-measure}
For $\beta>0$, the Wilson action associated with $\rho$ is
\begin{equation}
\label{eq:wilson-action-ch2}
 S_{M,N,\beta}(U)
 =\beta\sum_{p\subset\Lambda_{M,N}}
 \left(1-\frac1{d_\rho}\Re\chi_\rho(U_p)\right),
\end{equation}
where the sum runs over all unoriented plaquettes of the open cylinder, with one orientation chosen for each. The finite-volume Wilson measure is
\begin{equation}
\label{eq:wilson-measure-ch2}
 d\mu_{M,N,\beta}(U)
 =Z_{M,N,\beta}^{-1}e^{-S_{M,N,\beta}(U)}dU,
\end{equation}
where
\begin{equation}
\label{eq:wilson-partition-function}
 Z_{M,N,\beta}=\int_{\mathscr U_{M,N}}e^{-S_{M,N,\beta}(U)}dU.
\end{equation}
\end{definition}The integrand in \eqref{eq:wilson-partition-function} is continuous and strictly positive on the compact space $\mathscr U_{M,N}$. Consequently $0<Z_{M,N,\beta}<\infty$, and \eqref{eq:wilson-measure-ch2} defines a Borel probability measure.\begin{proposition}[Orientation independence and gauge invariance]
\label{prop:orientation-gauge-invariance}
The action in \eqref{eq:wilson-action-ch2} is independent of the chosen orientation of each plaquette. It is invariant under the gauge action \eqref{eq:gauge-action}. The product Haar measure and the Wilson measure are gauge invariant.
\end{proposition}\begin{proof}
Since $\rho$ is unitary,
\begin{equation}
\label{eq:character-inversion-real}
 \chi_\rho(g^{-1})=\overline{\chi_\rho(g)},
 \qquad g\in G.
\end{equation}
It follows that $\Re\chi_\rho(g^{-1})=\Re\chi_\rho(g)$, proving orientation independence. Let $p$ have initial vertex $z$. The factors in \eqref{eq:plaquette-holonomy} telescope under \eqref{eq:gauge-action}, giving
\begin{equation}
\label{eq:plaquette-gauge-conjugation}
 (g\cdot U)_p=g_zU_pg_z^{-1}.
\end{equation}
Characters are conjugation invariant, and therefore every summand in \eqref{eq:wilson-action-ch2} is gauge invariant. For each positively oriented edge $e=(z,\mu)$, the transformation $U_e\mapsto g_zU_eg_{z+\widehat\mu}^{-1}$ preserves normalized Haar measure by left and right invariance. The product measure $dU$ is therefore invariant. The invariance of \eqref{eq:wilson-measure-ch2} follows from the invariance of both the density and the reference measure.
\end{proof}The additive constant $\beta$ per plaquette in \eqref{eq:wilson-action-ch2} affects the partition function but not normalized expectations. It is convenient in transfer-matrix formulas to use the reduced plaquette weight
\begin{equation}
\label{eq:reduced-plaquette-weight}
 w_\beta(g)=\exp\left(\frac{\beta}{d_\rho}\Re\chi_\rho(g)\right).
\end{equation}
The Boltzmann factor is a global constant times the product of the weights \eqref{eq:reduced-plaquette-weight} over plaquettes. The positivity of the transfer operator rests on a property stronger than pointwise positivity. A kernel may be everywhere nonnegative and nevertheless fail to define a positive operator. The appropriate notion is positive type.\begin{definition}[Positive-type function]
\label{def:positive-type}
A continuous function $f:G\to\mathbb C$ is of positive type if, for every integer $r\geq1$, every $g_1,\ldots,g_r\in G$, and every $c_1,\ldots,c_r\in\mathbb C$,
\begin{equation}
\label{eq:positive-type-def}
 \sum_{i,j=1}^r\overline{c_i}c_j f(g_i^{-1}g_j)\geq0.
\end{equation}
Equivalently, the kernel $(g,h)\mapsto f(g^{-1}h)$ is positive semidefinite on every finite subset of $G$.
\end{definition}\begin{lemma}[Characters are of positive type]
\label{lem:characters-positive-type}
If $\pi:G\to U(V_\pi)$ is a finite-dimensional unitary representation, then its character $\chi_\pi$ is of positive type.
\end{lemma}\begin{proof}
Let $e_1,\ldots,e_{d_\pi}$ be an orthonormal basis of $V_\pi$. For arbitrary $g_i$ and $c_i$,
\begin{align}
\sum_{i,j=1}^r\overline{c_i}c_j\chi_\pi(g_i^{-1}g_j)
&=\sum_{i,j=1}^r\overline{c_i}c_j
  \Tr\bigl(\pi(g_i)^*\pi(g_j)\bigr)
\notag\\
&=\sum_{k=1}^{d_\pi}
 \left\|\sum_{j=1}^r c_j\pi(g_j)e_k\right\|_{V_\pi}^2\geq0.
\label{eq:character-positive-proof}
\end{align}
Thus \eqref{eq:positive-type-def} holds.
\end{proof}\begin{lemma}[Stability of positive type]
\label{lem:positive-type-stability}
Finite nonnegative linear combinations and pointwise products of continuous positive-type functions are of positive type. A uniform limit of continuous positive-type functions is of positive type.
\end{lemma}\begin{proof}
Nonnegative linear combinations preserve \eqref{eq:positive-type-def}. If $f$ and $h$ are positive type, then for any finite set $g_1,\ldots,g_r$ the matrices
\begin{equation}
\label{eq:schur-matrices}
 F_{ij}=f(g_i^{-1}g_j),
 \qquad
 H_{ij}=h(g_i^{-1}g_j)
\end{equation}
are positive semidefinite. Their entrywise product is positive semidefinite by the Schur product theorem, and it is the matrix associated with $fh$. Uniform limits preserve every finite quadratic form in \eqref{eq:positive-type-def}, and hence preserve positive type.
\end{proof}We shall use the Peter-Weyl theorem and the standard orthogonality relations for irreducible unitary representations of compact groups. These results, including the density of representative functions and the character expansion of central functions, may be found in \cite{BrockerTomDieck1985}. The next lemma records the particular consequence of faithfulness needed for strict positivity of the Wilson transfer matrix.\begin{lemma}[Generation of irreducible representations]
\label{lem:faithful-generates}
Let $\rho$ be faithful. Every irreducible continuous unitary representation $\pi$ of $G$ occurs as a subrepresentation of
\begin{equation}
\label{eq:tensor-generation}
 \rho^{\otimes m}\otimes\overline\rho^{\otimes n}
\end{equation}
for some integers $m,n\geq0$.
\end{lemma}\begin{proof}
Let $\mathcal R_\rho$ be the unital $*$-subalgebra of $C(G)$ generated by the matrix coefficients of $\rho$. Products of matrix coefficients of $\rho$ and $\overline\rho$ are precisely matrix coefficients of representations of the form \eqref{eq:tensor-generation}. Faithfulness implies that the matrix coefficients of $\rho$ separate points: if $g\neq h$, then $\rho(g)\neq\rho(h)$, so at least one matrix entry differs. The algebra $\mathcal R_\rho$ contains the constants and is closed under complex conjugation. The complex Stone-Weierstrass theorem therefore implies that $\mathcal R_\rho$ is uniformly dense in $C(G)$. Suppose that an irreducible representation $\pi$ did not occur in any representation of the form \eqref{eq:tensor-generation}. By the Peter-Weyl orthogonality relations, every matrix coefficient of $\pi$ would then be orthogonal in $L^2(G)$ to every element of $\mathcal R_\rho$. Since $\mathcal R_\rho$ is uniformly, and hence $L^2$, dense, each matrix coefficient of $\pi$ would vanish in $L^2(G)$, a contradiction. Thus $\pi$ occurs in some tensor product \eqref{eq:tensor-generation}.
\end{proof}\begin{theorem}[Strictly positive character expansion of the Wilson weight]
\label{thm:wilson-character-expansion}
For every $\beta>0$, the function $w_\beta$ in \eqref{eq:reduced-plaquette-weight} is a continuous central positive-type function. It admits an absolutely and uniformly convergent character expansion
\begin{equation}
\label{eq:wilson-character-expansion}
 w_\beta(g)=\sum_{\pi\in\widehat G}c_\pi(\beta)\chi_\pi(g),
 \qquad
 c_\pi(\beta)>0,
\end{equation}
where $\widehat G$ denotes the unitary dual of $G$. Moreover,
\begin{equation}
\label{eq:character-summability}
 \sum_{\pi\in\widehat G}c_\pi(\beta)d_\pi=w_\beta(e)<\infty.
\end{equation}
\end{theorem}\begin{proof}
Put $t=\beta/(2d_\rho)$. Since $\overline{\chi_\rho(g)}=\chi_{\overline\rho}(g)$,
\begin{equation}
\label{eq:wilson-exponential-product}
 w_\beta(g)=\exp\bigl(t\chi_\rho(g)\bigr)
              \exp\bigl(t\chi_{\overline\rho}(g)\bigr).
\end{equation}
The exponential series gives
\begin{equation}
\label{eq:wilson-tensor-series}
 w_\beta(g)=
 \sum_{m,n\geq0}\frac{t^{m+n}}{m!n!}
 \chi_{\rho^{\otimes m}\otimes\overline\rho^{\otimes n}}(g).
\end{equation}
The series converges absolutely and uniformly because
\begin{equation}
\label{eq:tensor-character-bound}
 \left|\chi_{\rho^{\otimes m}\otimes\overline\rho^{\otimes n}}(g)\right|
 \leq d_\rho^{m+n}
\end{equation}
for every $g\in G$, while
\begin{equation}
\label{eq:exponential-majorant}
 \sum_{m,n\geq0}\frac{(td_\rho)^{m+n}}{m!n!}=e^{2td_\rho}<\infty.
\end{equation}
Every tensor-product character in \eqref{eq:wilson-tensor-series} is a finite sum of irreducible characters with nonnegative integer multiplicities. Tonelli's theorem therefore permits rearrangement into \eqref{eq:wilson-character-expansion} with coefficients $c_\pi(\beta)\geq0$. By \Cref{lem:faithful-generates}, each irreducible $\pi$ occurs in at least one tensor product appearing in \eqref{eq:wilson-tensor-series}; the corresponding summand has strictly positive coefficient, and hence $c_\pi(\beta)>0$. Evaluating the nonnegative expansion at the identity gives \eqref{eq:character-summability}, because $\chi_\pi(e)=d_\pi$. Since $|\chi_\pi(g)|\leq d_\pi$, the Weierstrass test and \eqref{eq:character-summability} yield absolute and uniform convergence. Each character is of positive type by \Cref{lem:characters-positive-type}; \Cref{lem:positive-type-stability} now implies that $w_\beta$ is of positive type. Centrality follows from the conjugation invariance of the character.
\end{proof}\begin{corollary}[Single-link convolution operator]
\label{cor:single-link-convolution}
Define $C_\beta:L^2(G,dg)\to L^2(G,dg)$ by
\begin{equation}
\label{eq:single-link-convolution}
 (C_\beta f)(g)=\int_G w_\beta(gh^{-1})f(h)\,dh.
\end{equation}
Then $C_\beta$ is bounded, Hilbert-Schmidt, compact, self-adjoint, positivity preserving, positivity improving, positive semidefinite, and injective. If $\pi_{ij}$ is a matrix coefficient of an irreducible representation $\pi$, then
\begin{equation}
\label{eq:convolution-eigenvalue}
 C_\beta\pi_{ij}=\frac{c_\pi(\beta)}{d_\pi}\pi_{ij}.
\end{equation}
\end{corollary}\begin{proof}
The kernel $(g,h)\mapsto w_\beta(gh^{-1})$ is continuous on the compact space $G\times G$, and hence belongs to $L^2(G\times G)$. Thus $C_\beta$ is Hilbert-Schmidt and compact. Since $w_\beta(g^{-1})=w_\beta(g)$ is real, the kernel is symmetric, so $C_\beta$ is self-adjoint. Pointwise positivity of $w_\beta$ implies that $C_\beta$ preserves nonnegative functions. If $f\geq0$ is not zero in $L^2$, then its positive set has positive Haar measure and $w_\beta>0$ everywhere, giving $(C_\beta f)(g)>0$ for every $g$; this is positivity improvement. Positive semidefiniteness follows from positive type. Indeed, continuous functions are dense in $L^2(G)$, and for a simple function $f=\sum_{k=1}^r c_k\mathbf 1_{A_k}$ one approximates the integral quadratic form by finite positive-type sums. Equivalently, the Peter-Weyl expansion gives the diagonalization \eqref{eq:convolution-eigenvalue}; all eigenvalues are positive by \Cref{thm:wilson-character-expansion}. The orthogonality relations yield \eqref{eq:convolution-eigenvalue} directly. Since the Peter-Weyl matrix coefficients form an orthogonal basis of $L^2(G)$ and every eigenvalue in \eqref{eq:convolution-eigenvalue} is strictly positive, $C_\beta$ is injective.
\end{proof}
The transfer operator is most transparent on an open time cylinder, where temporal gauge can be imposed exactly and without a Faddeev-Popov determinant.  We write a configuration as
\begin{equation}
\label{eq:time-sliced-fields}
 U=\bigl((U_n)_{n=-M}^M,(V_n)_{n=-M}^{M-1}\bigr),
\end{equation}
where $U_n\in\mathscr X_N$ is the spatial configuration at time $n$ and $V_n\in G^{\Lambda_N}$ is the family of temporal links from time $n$ to time $n+1$.\Dtopic{technical.4}{Transfer factorization and the physical vacuum}
\begin{proposition}[Exact temporal-gauge reduction on an open cylinder]
\label{prop:temporal-gauge}
Let $F$ be a bounded gauge-invariant Borel function on $\mathscr U_{M,N}$.  There is a measurable bijection preserving product Haar measure from the link variables to the spatial links in temporal gauge and the gauge transformations on the noninitial slices.  In the gauge representative every temporal link is the identity.  Integrating out the gauge transformations gives
\begin{equation}
\label{eq:temporal-gauge-expectation}
 \int_{\mathscr U_{M,N}}F(U)e^{-S_{M,N,\beta}(U)}\,dU
 =\int_{\mathscr X_N^{2M+1}}F(\widetilde U,\mathbf 1)
 e^{-S_{M,N,\beta}(\widetilde U,\mathbf 1)}
 \prod_{n=-M}^M d\nu_N(\widetilde U_n).
\end{equation}
The same identity holds with $F=1$, and therefore normalized expectations of gauge-invariant observables are unchanged by temporal gauge.
\end{proposition}\begin{proof}
Fix the gauge transformation on the initial time slice by $g_{-M}(x)=e$.  Recursively define
\begin{equation}
\label{eq:temporal-gauge-recursion}
 g_{n+1}(x)=g_n(x)V_n(x),
 \qquad -M\leq n<M.
\end{equation}
Then the transformed temporal link is
\begin{equation}
\label{eq:temporal-link-trivialized}
 g_n(x)V_n(x)g_{n+1}(x)^{-1}=e.
\end{equation}
Define the transformed spatial links by
\begin{equation}
\label{eq:transformed-spatial-links}
 \widetilde U_n(x,j)=g_n(x)U_n(x,j)g_n(x+\widehat j)^{-1}.
\end{equation}
The map from $(U,V)$ to $((\widetilde U_n)_{-M\le n\le M},(g_n)_{-M<n\le M})$ is bijective.  Indeed, from the new variables one recovers
\begin{equation}
\label{eq:inverse-temporal-change}
 V_n(x)=g_n(x)^{-1}g_{n+1}(x),
 \qquad
 U_n(x,j)=g_n(x)^{-1}\widetilde U_n(x,j)g_n(x+\widehat j).
\end{equation}
For fixed $g_n$, the map $U_n(x,j)\mapsto\widetilde U_n(x,j)$ is a left-right translation and preserves Haar measure.  At each recursion step, $V_n(x)\mapsto g_{n+1}(x)=g_n(x)V_n(x)$ is a left translation and also preserves Haar measure.  Applying Fubini's theorem successively gives
\begin{equation}
\label{eq:Haar-factorization-temporal}
 \prod_{n=-M}^M d\nu_N(U_n)
 \prod_{n=-M}^{M-1}\prod_{x\in\Lambda_N}dV_n(x)
 =\prod_{n=-M}^M d\nu_N(\widetilde U_n)
 \prod_{n=-M+1}^M\prod_{x\in\Lambda_N}dg_n(x).
\end{equation}
Gauge invariance of $F$ and of the action, established in \Cref{prop:orientation-gauge-invariance}, gives
\begin{equation}
\label{eq:gauge-invariance-change}
 F(U,V)=F(\widetilde U,\mathbf 1),
 \qquad
 S_{M,N,\beta}(U,V)=S_{M,N,\beta}(\widetilde U,\mathbf 1).
\end{equation}
The $g_n$ integrals in \eqref{eq:Haar-factorization-temporal} equal one because Haar measure is normalized, yielding \eqref{eq:temporal-gauge-expectation}.
\end{proof}We now decompose the temporally gauge-fixed action into spatial and temporal plaquettes.  Let $\mathcal P_N^s$ be the set of spatial plaquettes on one slice.  Define the reduced spatial potential
\begin{equation}
\label{eq:spatial-potential}
 \mathcal V_{N,\beta}(U)
 =-\frac{\beta}{d_\rho}
 \sum_{p\in\mathcal P_N^s}\Re\chi_\rho(U_p).
\end{equation}
For $U',U\in\mathscr X_N$, define the temporal interaction
\begin{equation}
\label{eq:temporal-interaction}
 \mathcal W_{N,\beta}(U',U)
 =-\frac{\beta}{d_\rho}
 \sum_{e\in E_N^+}\Re\chi_\rho(U'_eU_e^{-1}).
\end{equation}
The orientation convention for a temporal plaquette may replace $U'_eU_e^{-1}$ by its inverse, which does not change the real part of the character. Up to the additive constant $\beta$ times the number of plaquettes, the temporally gauge-fixed Wilson action is
\begin{equation}
\label{eq:action-slice-decomposition}
 \widetilde S_{M,N,\beta}
 =\sum_{n=-M}^M\mathcal V_{N,\beta}(U_n)
 +\sum_{n=-M}^{M-1}\mathcal W_{N,\beta}(U_{n+1},U_n).
\end{equation}
Introduce the strictly positive multiplication function
\begin{equation}
\label{eq:half-potential-multiplier}
 m_{N,\beta}(U)=\exp\left(-\frac12\mathcal V_{N,\beta}(U)\right)
\end{equation}
and the kinetic kernel
\begin{equation}
\label{eq:kinetic-kernel}
 k_{N,\beta}(U',U)
 =\exp\left(-\mathcal W_{N,\beta}(U',U)\right)
 =\prod_{e\in E_N^+}w_\beta(U'_eU_e^{-1}).
\end{equation}
The symmetric one-slab kernel is
\begin{equation}
\label{eq:one-slab-kernel}
 K_{N,\beta}(U',U)
 =m_{N,\beta}(U')k_{N,\beta}(U',U)m_{N,\beta}(U).
\end{equation}\begin{proposition}[Exact transfer factorization]
\label{prop:transfer-factorization}
Let $B_-,B_+\in L^2(\mathscr X_N,\nu_N)$ be bounded.  Let $A_1,\ldots,A_r$ be bounded multiplication operators on $L^2(\mathscr X_N,\nu_N)$ inserted at times
\begin{equation}
\label{eq:insertion-times}
 -M\leq n_1<\cdots<n_r\leq M.
\end{equation}
Define the integral operator $T_{N,\beta}$ by the kernel \eqref{eq:one-slab-kernel}.  Then the temporally gauge-fixed path integral with boundary functions $B_-$ and $B_+$ is
\begin{align}
&\int \overline{B_+(U_M)}
 \left(\prod_{j=1}^r A_j(U_{n_j})\right)
 B_-(U_{-M})\notag\\
&\qquad{}\times \prod_{n=-M}^{M}e^{-\mathcal V_{N,\beta}(U_n)}
 \prod_{n=-M}^{M-1}e^{-\mathcal W_{N,\beta}(U_{n+1},U_n)}
 \prod_{n=-M}^{M}d\nu_N(U_n)
\notag\\
&\qquad =
 \left\langle m_{N,\beta}B_+,
 T_{N,\beta}^{M-n_r}A_rT_{N,\beta}^{n_r-n_{r-1}}
 \cdots A_1T_{N,\beta}^{n_1+M}
 m_{N,\beta}B_-\right\rangle_{L^2(\nu_N)}.
\label{eq:transfer-factorization}
\end{align}
When there are no insertions, the right-hand side is
\begin{equation}
\label{eq:no-insertion-transfer}
 \langle m_{N,\beta}B_+,T_{N,\beta}^{2M}m_{N,\beta}B_-\rangle.
\end{equation}
\end{proposition}\begin{proof}
The product of kernels \eqref{eq:one-slab-kernel} over the $2M$ time slabs contributes one factor $m_{N,\beta}(U_n)^2=e^{-\mathcal V_{N,\beta}(U_n)}$ at every interior slice and one factor $m_{N,\beta}$ at each boundary slice.  The additional boundary multipliers in \eqref{eq:transfer-factorization} supply the remaining half-potentials.  Successive application of Fubini's theorem then identifies integration over each intermediate spatial configuration with composition of the integral operator $T_{N,\beta}$.  Since all factors are bounded on compact spaces, the integrand is absolutely integrable and the repeated integrations are justified.  Insertion of each multiplication operator at its designated slice gives the displayed operator product.
\end{proof}
Let
\begin{equation}
\label{eq:one-slice-Hilbert}
 \mathcal H_N=L^2(\mathscr X_N,\nu_N).
\end{equation}
The spatial gauge group is
\begin{equation}
\label{eq:spatial-gauge-group}
 \mathscr G_N=G^{\Lambda_N}.
\end{equation}
It acts unitarily on $\mathcal H_N$ by
\begin{equation}
\label{eq:gauge-unitary-representation}
 (\Gamma_N(g)f)(U)=f(g^{-1}\cdot U).
\end{equation}
The physical one-slice Hilbert space is the closed invariant subspace
\begin{equation}
\label{eq:physical-Hilbert}
 \mathcal H_N^{\mathrm{phys}}
 =\{f\in\mathcal H_N:\Gamma_N(g)f=f\text{ for every }g\in\mathscr G_N\}.
\end{equation}\begin{lemma}[Gauge projection]
\label{lem:gauge-projection}
The Bochner integral
\begin{equation}
\label{eq:gauge-projection}
 \Pi_N=\int_{\mathscr G_N}\Gamma_N(g)\,dg
\end{equation}
exists in the strong operator topology and is the orthogonal projection of $\mathcal H_N$ onto $\mathcal H_N^{\mathrm{phys}}$.
\end{lemma}\begin{proof}
For fixed $f\in\mathcal H_N$, the map $g\mapsto\Gamma_N(g)f$ is strongly measurable and norm bounded by $\|f\|$, so the Bochner integral exists. Haar invariance gives
\begin{equation}
\label{eq:projection-invariance}
 \Gamma_N(h)\Pi_Nf
 =\int\Gamma_N(hg)f\,dg
 =\Pi_Nf,
\end{equation}
so the range lies in the invariant subspace. If $f$ is invariant, then $\Pi_Nf=f$. Furthermore,
\begin{equation}
\label{eq:projection-self-adjoint}
 \Pi_N^*=\int\Gamma_N(g)^*\,dg
 =\int\Gamma_N(g^{-1})\,dg
 =\Pi_N,
\end{equation}
while $\Pi_N^2=\Pi_N$ follows from two applications of Haar invariance. Hence $\Pi_N$ is the orthogonal projection onto the invariant subspace.
\end{proof}\begin{theorem}[Analytic properties of the transfer operator]
\label{thm:transfer-operator-properties}
The operator $T_{N,\beta}$ defined by \eqref{eq:one-slab-kernel} is a nonzero compact self-adjoint operator on $\mathcal H_N$. It is positivity preserving, positivity improving, positive semidefinite, and injective. It commutes with $\Gamma_N(g)$ for every $g\in\mathscr G_N$ and therefore reduces the physical subspace \eqref{eq:physical-Hilbert}.
\end{theorem}\begin{proof}
The kernel $K_{N,\beta}$ is continuous on the compact space $\mathscr X_N\times\mathscr X_N$, and hence belongs to $L^2(\nu_N\otimes\nu_N)$. Thus $T_{N,\beta}$ is Hilbert-Schmidt and compact. The identities
\begin{equation}
\label{eq:kernel-symmetry}
 k_{N,\beta}(U',U)=k_{N,\beta}(U,U'),
 \qquad
 K_{N,\beta}(U',U)=K_{N,\beta}(U,U')
\end{equation}
follow from $w_\beta(g^{-1})=w_\beta(g)$, so the operator is self-adjoint. The kinetic operator with kernel $k_{N,\beta}$ is the tensor product, over the finite set $E_N^+$, of copies of the single-link convolution operator in \Cref{cor:single-link-convolution}. It is therefore positive semidefinite and injective. Multiplication by $m_{N,\beta}$ is bounded, self-adjoint, and boundedly invertible because $m_{N,\beta}$ is continuous and strictly positive on the compact space $\mathscr X_N$. Consequently
\begin{equation}
\label{eq:transfer-factor-operator}
 T_{N,\beta}=M_{m_{N,\beta}}\,C_{N,\beta}\,M_{m_{N,\beta}}
\end{equation}
with $C_{N,\beta}\geq0$ injective, proving positive semidefiniteness and injectivity of $T_{N,\beta}$. The kernel is strictly positive pointwise. If $f\geq0$ and $f\neq0$, then the set on which $f>0$ has positive measure, and therefore
\begin{equation}
\label{eq:positivity-improving}
 (T_{N,\beta}f)(U')
 =\int K_{N,\beta}(U',U)f(U)\,d\nu_N(U)>0
\end{equation}
for every $U'\in\mathscr X_N$. Hence the operator is positivity improving. It remains to prove gauge covariance. Since the spatial potential is gauge invariant,
\begin{equation}
\label{eq:potential-gauge-invariance}
 m_{N,\beta}(g\cdot U)=m_{N,\beta}(U).
\end{equation}
For a spatial edge $e=(x,j)$, simultaneous gauge transformation of $U'$ and $U$ gives
\begin{equation}
\label{eq:kinetic-gauge-conjugation}
 (g\cdot U')_e(g\cdot U)_e^{-1}
 =g_xU'_eU_e^{-1}g_x^{-1}.
\end{equation}
Centrality of $w_\beta$ therefore implies
\begin{equation}
\label{eq:kernel-gauge-invariance}
 K_{N,\beta}(g\cdot U',g\cdot U)=K_{N,\beta}(U',U).
\end{equation}
Changing variables in the defining integral yields
\begin{equation}
\label{eq:transfer-commutes-gauge}
 T_{N,\beta}\Gamma_N(g)=\Gamma_N(g)T_{N,\beta}.
\end{equation}
The physical subspace is consequently reducing.
\end{proof}The construction just given is the pure-gauge transfer-matrix construction in temporal gauge. L\"uscher's theorem \cite{r11} establishes the corresponding self-adjoint strictly positive transfer matrix in the conventional lattice-gauge formulation and proves its equivalence with the gauge-invariant physical sector. The explicit reduction in \Cref{prop:temporal-gauge,prop:transfer-factorization} verifies that, for gauge-invariant observables on an open cylinder, the operator above has exactly the Wilson path-integral matrix elements.\begin{theorem}[Simple maximal eigenvalue and gauge-invariant vacuum]
\label{thm:finite-volume-vacuum}
Let
\begin{equation}
\label{eq:transfer-spectral-radius}
 r_{N,\beta}=\|T_{N,\beta}\|.
\end{equation}
Then $r_{N,\beta}>0$ is a simple eigenvalue. There exists a unique normalized eigenfunction $\Omega_{N,\beta}\in\mathcal H_N$ satisfying
\begin{equation}
\label{eq:ground-state-eigenvalue}
 T_{N,\beta}\Omega_{N,\beta}=r_{N,\beta}\Omega_{N,\beta},
 \qquad
 \Omega_{N,\beta}(U)>0
\end{equation}
for every $U\in\mathscr X_N$. The eigenfunction is continuous, bounded away from zero, and gauge invariant. The maximal eigenvalue of the restriction of $T_{N,\beta}$ to $\mathcal H_N^{\mathrm{phys}}$ is also $r_{N,\beta}$ and is simple there.
\end{theorem}\begin{proof}
The operator is nonzero, compact, self-adjoint, and positive semidefinite. Hence its norm $r_{N,\beta}>0$ belongs to the spectrum and is an eigenvalue. Let $f$ be a normalized eigenvector with eigenvalue $r_{N,\beta}$. Since the kernel is nonnegative,
\begin{equation}
\label{eq:absolute-value-transfer}
 |T_{N,\beta}f|\leq T_{N,\beta}|f|
\end{equation}
pointwise. Moreover,
\begin{align}
 r_{N,\beta}
 &=\langle f,T_{N,\beta}f\rangle
 \leq\langle |f|,T_{N,\beta}|f|\rangle
 \leq r_{N,\beta}\|f\|^2
 =r_{N,\beta}.
\label{eq:variational-equality-ground}
\end{align}
Thus $|f|$ is also a normalized maximizer of the Rayleigh quotient and therefore an eigenvector at $r_{N,\beta}$. Positivity improvement gives $T_{N,\beta}|f|>0$ everywhere, so $|f|>0$ almost everywhere. Since
\begin{equation}
\label{eq:ground-state-continuity}
 |f|=r_{N,\beta}^{-1}T_{N,\beta}|f|,
\end{equation}
continuity of the kernel implies that $|f|$ has a continuous representative which is strictly positive at every point. To prove simplicity, first consider a real eigenvector $g$ at $r_{N,\beta}$. Write $g=g_+-g_-$ with $g_+,g_-\geq0$ and disjoint supports. If both $g_+$ and $g_-$ are nonzero, positivity improvement gives
\begin{equation}
\label{eq:strict-cross-term}
 \langle g_+,T_{N,\beta}g_-\rangle>0.
\end{equation}
Since $|g|=g_++g_-$,
\begin{align}
\langle |g|,T_{N,\beta}|g|\rangle
-\langle g,T_{N,\beta}g\rangle
=4\langle g_+,T_{N,\beta}g_-\rangle>0,
\label{eq:sign-change-contradiction}
\end{align}
contradicting the maximality of the Rayleigh quotient for both $g$ and $|g|$. Hence every nonzero real eigenvector at the maximal eigenvalue has a fixed sign and is strictly positive or strictly negative. If $f_1$ and $f_2$ are two strictly positive normalized eigenfunctions at $r_{N,\beta}$, continuity and compactness imply that the ratio $f_1/f_2$ attains its minimum $c>0$. The function $h=f_1-cf_2$ is nonnegative, is an eigenfunction at $r_{N,\beta}$, and vanishes at some point. Positivity improvement implies that a nonzero nonnegative eigenfunction is strictly positive everywhere, so $h=0$. Thus $f_1=cf_2$, and normalization gives $c=1$. A complex eigenvector has real and imaginary parts in the same eigenspace because the kernel is real. The preceding argument shows that the real eigenspace is one-dimensional, and therefore the complex eigenspace is also one-dimensional. Choose the unique normalized strictly positive representative and call it $\Omega_{N,\beta}$. For any $g\in\mathscr G_N$, commutation \eqref{eq:transfer-commutes-gauge} shows that $\Gamma_N(g)\Omega_{N,\beta}$ is another normalized eigenvector at $r_{N,\beta}$. It is strictly positive, and uniqueness gives
\begin{equation}
\label{eq:ground-state-gauge-invariant}
 \Gamma_N(g)\Omega_{N,\beta}=\Omega_{N,\beta}.
\end{equation}
Hence the ground state belongs to the physical subspace. Since it is continuous and strictly positive on a compact space, it has a positive minimum. The restriction to the physical subspace contains this eigenvector, so its norm is at least $r_{N,\beta}$ and at most the norm of the full operator; equality follows. Simplicity is inherited from the full Hilbert space.
\end{proof}Normalize the transfer operator by
\begin{equation}
\label{eq:normalized-transfer}
 \widehat T_{N,\beta}=r_{N,\beta}^{-1}T_{N,\beta}.
\end{equation}
Multiplication of every transfer step by the same positive scalar changes the vacuum-energy zero but cancels from normalized finite-time correlation functions. The normalized operator has spectrum contained in $[0,1]$, is injective, and satisfies
\begin{equation}
\label{eq:normalized-ground-state}
 \widehat T_{N,\beta}\Omega_{N,\beta}=\Omega_{N,\beta}.
\end{equation}\begin{definition}[Finite-volume transfer Hamiltonian]
\label{def:finite-volume-Hamiltonian}
The finite-volume transfer Hamiltonian is
\begin{equation}
\label{eq:finite-volume-Hamiltonian}
 H_{a,N,\beta}=-\frac1a\log \widehat T_{N,\beta},
\end{equation}
where the logarithm is defined by the Borel functional calculus. Its domain is
\begin{equation}
\label{eq:Hamiltonian-domain}
 \Dom(H_{a,N,\beta})
 =\left\{f\in\mathcal H_N:
 \int_{(0,1]}\frac{|\log\lambda|^2}{a^2}
 \,d\langle f,E_{\widehat T}(\lambda)f\rangle<\infty\right\}.
\end{equation}
The physical Hamiltonian is the restriction to the reducing subspace $\mathcal H_N^{\mathrm{phys}}$.
\end{definition}\begin{proposition}[Self-adjointness and vacuum normalization]
\label{prop:Hamiltonian-self-adjoint}
The operator $H_{a,N,\beta}$ is densely defined, nonnegative, and self-adjoint. Its kernel is one-dimensional and equals $\mathbb C\Omega_{N,\beta}$. Moreover,
\begin{equation}
\label{eq:transfer-exponential-H}
 \widehat T_{N,\beta}=e^{-aH_{a,N,\beta}}.
\end{equation}
The same statements hold on the physical subspace.
\end{proposition}\begin{proof}
The function $\lambda\mapsto-a^{-1}\log\lambda$ is real and nonnegative on $(0,1]$. Since $\widehat T_{N,\beta}$ is self-adjoint and injective, its spectral measure has no atom at zero, although zero may be an accumulation point of the spectrum. The spectral projections of $\widehat T_{N,\beta}$ onto $[\varepsilon,1]$ increase strongly to the identity as $\varepsilon\downarrow0$, and their ranges lie in \eqref{eq:Hamiltonian-domain}. The domain is therefore dense. The spectral theorem gives self-adjointness, nonnegativity, and \eqref{eq:transfer-exponential-H}. The kernel of $H_{a,N,\beta}$ is the eigenspace of $\widehat T_{N,\beta}$ at eigenvalue one, which is $\mathbb C\Omega_{N,\beta}$ by \Cref{thm:finite-volume-vacuum}. The physical subspace reduces the transfer operator and contains the ground state, so the same reasoning applies to the restriction.
\end{proof}
We next recover reflection positivity from the transfer kernel and identify the zero-temperature Euclidean process associated with the finite-volume vacuum.  The finite-cylinder statement is formulated with the link reflection about the plane halfway between times $0$ and $1$. Let
\begin{equation}
\label{eq:time-reflection-sites}
 \theta(n,x)=(1-n,x).
\end{equation}
On spatial links, $\theta$ acts by transporting the link to the reflected time slice without reversing its spatial orientation. On temporal links, reflection reverses orientation. In temporal gauge, the action on a time-sliced spatial field is simply
\begin{equation}
\label{eq:reflection-time-slices}
 (\theta U)_n=U_{1-n}.
\end{equation}
For a bounded positive-time cylinder function $F$, define
\begin{equation}
\label{eq:Theta-cylinder}
 (\Theta F)(U)=\overline{F(\theta U)}.
\end{equation}For $M\geq1$, consider the time slices $-M+1,\ldots,M$ and the reflection-symmetric path measure
\begin{equation}
\label{eq:finite-path-measure}
 d\mathbb P_{M,N,\beta}
 =\mathcal Z_{M,N,\beta}^{-1}
 m_{N,\beta}(U_{-M+1})m_{N,\beta}(U_M)
 \prod_{n=-M+1}^{M-1}K_{N,\beta}(U_{n+1},U_n)
 \prod_{n=-M+1}^{M}d\nu_N(U_n).
\end{equation}
The endpoint factors restore the missing half-potentials in the product of symmetric one-slab kernels.  By \Cref{prop:temporal-gauge}, normalized expectations of gauge-invariant observables under \eqref{eq:finite-path-measure} agree with the corresponding open-cylinder Wilson expectations.\begin{theorem}[Finite-cylinder link reflection positivity]
\label{thm:finite-cylinder-rp}
For every bounded cylinder function $F$ depending only on the time slices $1,\ldots,M$,
\begin{equation}
\label{eq:finite-rp}
 \int (\Theta F)F\,d\mathbb P_{M,N,\beta}\geq0.
\end{equation}
Consequently the original Wilson measure is reflection positive on the positive-time gauge-invariant cylinder algebra.
\end{theorem}\begin{proof}
Define a function $\Phi_F\in\mathcal H_N$ by integrating over the strictly positive-time slices except the first one:
\begin{align}
\Phi_F(U_1)
&=\int_{\mathscr X_N^{M-1}}
 F(U_1,\ldots,U_M)m_{N,\beta}(U_M)
 \prod_{n=1}^{M-1}K_{N,\beta}(U_{n+1},U_n)
 \prod_{n=2}^{M}d\nu_N(U_n).
\label{eq:future-boundary-vector}
\end{align}
Boundedness of $F$ and of the kernel on compact spaces implies $\Phi_F\in L^2(\nu_N)$.  Reflection symmetry of the kernel and of the endpoint factors shows that integration over the negative-time half of $(\Theta F)$ gives $\overline{\Phi_F(U_0)}$. Hence
\begin{align}
\int(\Theta F)F\,d\mathbb P_{M,N,\beta}
&=\mathcal Z_{M,N,\beta}^{-1}
 \int\overline{\Phi_F(U_0)}K_{N,\beta}(U_1,U_0)
 \Phi_F(U_1)\,d\nu_N(U_0)d\nu_N(U_1)
\notag\\
&=\mathcal Z_{M,N,\beta}^{-1}
 \langle\Phi_F,T_{N,\beta}\Phi_F\rangle_{\mathcal H_N}\geq0,
\label{eq:rp-as-positive-transfer}
\end{align}
where the final inequality follows from \Cref{thm:transfer-operator-properties}. The temporal-gauge reduction in \Cref{prop:temporal-gauge} identifies gauge-invariant Wilson expectations with the temporally gauge-fixed expectations. Thus the original Wilson measure is reflection positive on the physical cylinder algebra. This is the transfer-kernel version of the Osterwalder-Seiler factorization \cite{r12}; the corresponding site-reflection statement for the Wilson action is treated in \cite{r36}.
\end{proof}The normalized finite-volume vacuum produces a stationary Euclidean process.  This process gives the most transparent realization of the Osterwalder-Schrader Hilbert space and makes the connection with spectral geometry exact.\Dtopic{technical.5}{The stationary transfer process}
\begin{definition}[Ground-state probability measure and transition kernel]
\label{def:ground-state-measure-kernel}
Define
\begin{equation}
\label{eq:ground-state-probability}
 d\pi_{N,\beta}(U)=\Omega_{N,\beta}(U)^2d\nu_N(U).
\end{equation}
Since $\Omega_{N,\beta}$ is normalized, $\pi_{N,\beta}$ is a probability measure.  Define
\begin{equation}
\label{eq:ground-state-Markov-kernel}
 p_{N,\beta}(U,dV)
 =\frac{\widehat K_{N,\beta}(U,V)\Omega_{N,\beta}(V)}
 {\Omega_{N,\beta}(U)}d\nu_N(V),
\end{equation}
where $\widehat K_{N,\beta}=r_{N,\beta}^{-1}K_{N,\beta}$.
\end{definition}\begin{theorem}[Ground-state transform and reversibility]
\label{thm:ground-state-transform-ch2}
Multiplication by $\Omega_{N,\beta}$ defines a unitary operator
\begin{equation}
\label{eq:ground-state-unitary}
 \mathcal U_{N,\beta}:L^2(\pi_{N,\beta})\longrightarrow L^2(\nu_N),
 \qquad
 \mathcal U_{N,\beta}f=\Omega_{N,\beta}f.
\end{equation}
The conjugate operator
\begin{equation}
\label{eq:Markov-operator}
 P_{N,\beta}=\mathcal U_{N,\beta}^{-1}
 \widehat T_{N,\beta}\mathcal U_{N,\beta}
\end{equation}
acts by
\begin{equation}
\label{eq:Markov-kernel-action}
 (P_{N,\beta}f)(U)=\int f(V)p_{N,\beta}(U,dV).
\end{equation}
It is a compact, injective, positive self-adjoint Markov contraction.  The measure $\pi_{N,\beta}$ is invariant and the detailed-balance identity
\begin{equation}
\label{eq:detailed-balance}
 \pi_{N,\beta}(dU)p_{N,\beta}(U,dV)
 =\pi_{N,\beta}(dV)p_{N,\beta}(V,dU)
\end{equation}
holds.  The eigenspace at one consists of the constants. Its unit vectors are $z\mathbf 1$ with $|z|=1$, so $\mathbf 1$ is its unique nonnegative unit vector.
\end{theorem}\begin{proof}
Equation \eqref{eq:ground-state-probability} gives
\begin{equation}
\label{eq:ground-state-unitary-norm}
 \|\mathcal U_{N,\beta}f\|_{L^2(\nu_N)}^2
 =\int|f(U)|^2\Omega_{N,\beta}(U)^2d\nu_N(U)
 =\|f\|_{L^2(\pi_{N,\beta})}^2.
\end{equation}
Since $\Omega_{N,\beta}$ is bounded above and below by positive constants, multiplication by its inverse maps $L^2(\nu_N)$ onto $L^2(\pi_{N,\beta})$, proving unitarity. Substitution of the kernel of $\widehat T_{N,\beta}$ into \eqref{eq:Markov-operator} gives \eqref{eq:Markov-kernel-action}.  The eigenvalue equation \eqref{eq:normalized-ground-state} implies
\begin{equation}
\label{eq:Markov-normalization}
 \int p_{N,\beta}(U,dV)
 =\frac{(\widehat T_{N,\beta}\Omega_{N,\beta})(U)}
 {\Omega_{N,\beta}(U)}=1.
\end{equation}
Thus $p_{N,\beta}$ is a probability kernel and $P_{N,\beta}\mathbf 1=\mathbf 1$.  Positivity preservation follows from the nonnegative kernel.  Compactness, injectivity, positivity as an operator, self-adjointness, and the spectrum are preserved by unitary conjugation. Using symmetry of $\widehat K_{N,\beta}$,
\begin{align}
\pi_{N,\beta}(dU)p_{N,\beta}(U,dV)
&=\Omega_{N,\beta}(U)\Omega_{N,\beta}(V)
 \widehat K_{N,\beta}(U,V)d\nu_N(U)d\nu_N(V),
\label{eq:reversible-measure}
\end{align}
which is symmetric under interchange of $U$ and $V$. This proves detailed balance and invariance. The eigenspace at one is unitarily equivalent to the eigenspace of $\widehat T_{N,\beta}$ at one, which is one-dimensional by \Cref{thm:finite-volume-vacuum}. Since $\pi_{N,\beta}$ is a probability measure, $\|z\mathbf1\|=|z|$. Nonnegativity fixes the phase of a unit constant to be one.
\end{proof}The transition kernel in \eqref{eq:ground-state-Markov-kernel} and the initial law $\pi_{N,\beta}$ determine, by the Kolmogorov extension theorem, a stationary Markov probability measure $\mathbb P_{N,\beta}^{\mathrm{vac}}$ on $\mathscr X_N^{\mathbb Z}$. Detailed balance implies invariance under time reflection $n\mapsto-n$.\begin{theorem}[Osterwalder-Schrader realization of the stationary process]
\label{thm:OS-Markov-realization}
Let $\mathcal A_+$ be the algebra of bounded cylinder functions depending on times $0,1,2,\ldots$, and let
\begin{equation}
\label{eq:OS-form-stationary}
 (F,G)_{\mathrm{OS}}
 =\mathbb E_{\mathbb P_{N,\beta}^{\mathrm{vac}}}
 \bigl[\overline{F(X_{-\cdot})}G(X_\cdot)\bigr].
\end{equation}
Then the form is positive semidefinite.  The quotient-completion Osterwalder-Schrader Hilbert space is canonically unitarily equivalent to $L^2(\pi_{N,\beta})$.  Under this identification, one-step positive-time translation is represented by $P_{N,\beta}$, and the corresponding Hamiltonian is unitarily equivalent to $H_{a,N,\beta}$.
\end{theorem}\begin{proof}
Let $F\in\mathcal A_+$.  By the Markov property, conditional on $X_0$, the future $(X_n)_{n\geq0}$ and the past $(X_{-n})_{n\geq0}$ are independent.  Reversibility makes their conditional laws identical.  Set
\begin{equation}
\label{eq:conditional-boundary-map}
 (\mathcal JF)(x)=\mathbb E[F\mid X_0=x].
\end{equation}
Conditional independence and reversibility give
\begin{equation}
\label{eq:OS-conditional-factorization}
 (F,G)_{\mathrm{OS}}
 =\int_{\mathscr X_N}\overline{(\mathcal JF)(x)}
 (\mathcal JG)(x)d\pi_{N,\beta}(x).
\end{equation}
In particular $(F,F)_{\mathrm{OS}}\geq0$.  The null space is the kernel of $\mathcal J$, so \eqref{eq:OS-conditional-factorization} makes $\mathcal J$ an isometry from the quotient into $L^2(\pi_{N,\beta})$.  Every bounded function of $X_0$ belongs to $\mathcal A_+$ and is fixed by $\mathcal J$; bounded functions are dense in $L^2(\pi_{N,\beta})$.  Hence the isometry is onto after completion. Let $\tau$ denote one-step positive-time translation.  If $f$ depends only on $X_0$, then
\begin{equation}
\label{eq:translation-Markov}
 \mathcal J(\tau f)(x)
 =\mathbb E[f(X_1)\mid X_0=x]
 =(P_{N,\beta}f)(x).
\end{equation}
By the Markov property the same intertwining holds on all cylinder functions, and then by density on the completed space. Finally, \eqref{eq:Markov-operator} shows that $P_{N,\beta}$ is unitarily equivalent to $\widehat T_{N,\beta}$.  Functional calculus therefore identifies $-a^{-1}\log P_{N,\beta}$ with $H_{a,N,\beta}$ under the composition of the two unitary equivalences.  This finite-dimensional path-space construction is the lattice instance of the semigroup form of Osterwalder-Schrader reconstruction developed in \cite{r8,r9,Klein1978}.
\end{proof} 
The reversible Markov representation converts the finite-cutoff mass problem into a coercivity problem on the weighted configuration space $(\mathscr X_N,\pi_{N,\beta})$.  Define the time-normalized transfer form
\begin{equation}
\label{eq:transfer-dirichlet-form}
 \mathcal E_{a,N,\beta}(f,g)
 =\frac1a\langle f,(I-P_{N,\beta})g\rangle_{L^2(\pi_{N,\beta})}.
\end{equation}
Because $P_{N,\beta}$ is a bounded self-adjoint contraction, this is a bounded, closed, nonnegative symmetric form with domain all of $L^2(\pi_{N,\beta})$.\begin{proposition}[Jump-kernel representation]
\label{prop:jump-kernel-dirichlet}
For every $f\in L^2(\pi_{N,\beta})$,
\begin{equation}
\label{eq:jump-kernel-dirichlet}
 \mathcal E_{a,N,\beta}(f,f)
 =\frac1{2a}\int_{\mathscr X_N}\int_{\mathscr X_N}
 |f(U)-f(V)|^2\,
 \pi_{N,\beta}(dU)p_{N,\beta}(U,dV).
\end{equation}
In particular, $\mathcal E_{a,N,\beta}$ is a Markovian Dirichlet form: for every normal contraction $\eta:\mathbb R\to\mathbb R$ satisfying $|\eta(s)-\eta(t)|\leq|s-t|$ and $\eta(0)=0$,
\begin{equation}
\label{eq:Markov-property-form}
 \mathcal E_{a,N,\beta}(\eta\circ f,\eta\circ f)
 \leq \mathcal E_{a,N,\beta}(f,f)
\end{equation}
for every real-valued $f\in L^2(\pi_{N,\beta})$.
\end{proposition}\begin{proof}
Detailed balance and the Markov normalization give
\begin{align}
&\int\int |f(U)-f(V)|^2\pi(dU)p(U,dV)
\notag\\
&\quad=\int\int\bigl(|f(U)|^2+|f(V)|^2
 -2\Re\overline{f(U)}f(V)\bigr)\pi(dU)p(U,dV)
\notag\\
&\quad=2\|f\|_{L^2(\pi)}^2-2\Re\langle f,Pf\rangle_{L^2(\pi)}.
\label{eq:jump-form-expansion}
\end{align}
Self-adjointness of $P$ makes $\langle f,Pf\rangle$ real, proving \eqref{eq:jump-kernel-dirichlet}.  The contraction estimate follows pointwise from
\begin{equation}
\label{eq:normal-contraction-pointwise}
 |\eta(f(U))-\eta(f(V))|\leq|f(U)-f(V)|
\end{equation}
and integration in \eqref{eq:jump-kernel-dirichlet}.
\end{proof}The physical subspace in the Markov representation is
\begin{equation}
\label{eq:physical-Markov-subspace}
 L^2(\pi_{N,\beta})^{\mathscr G_N}
 =\{f:f(g\cdot U)=f(U)\text{ for all }g\in\mathscr G_N\}.
\end{equation}
Gauge invariance of $\Omega_{N,\beta}$ makes the unitary map \eqref{eq:ground-state-unitary} preserve the physical sector.  The vacuum vector is the constant function one.\begin{definition}[Finite-volume transfer Poincar\'e constant]
\label{def:finite-volume-Poincare}
The physical time-normalized Poincar\'e constant is
\begin{equation}
\label{eq:finite-volume-Poincare}
 \mathfrak m_{a,N,\beta}
 =\inf\left\{
 \frac{\mathcal E_{a,N,\beta}(f,f)}{\|f\|_{L^2(\pi_{N,\beta})}^2}:
 0\neq f\in L^2(\pi_{N,\beta})^{\mathscr G_N},\ 
 \int f\,d\pi_{N,\beta}=0
 \right\}.
\end{equation}
The physical Hamiltonian gap is
\begin{equation}
\label{eq:finite-volume-physical-gap}
 m_{a,N,\beta}
 =\inf\bigl(\operatorname{spec}(H_{a,N,\beta}|_{\mathcal H_N^{\mathrm{phys}}})
 \setminus\{0\}\bigr).
\end{equation}
\end{definition}\begin{theorem}[Exact relation between transfer coercivity and physical energy]
\label{thm:Poincare-physical-gap-relation}
Fix $a>0$. For $G\ne\{1\}$, let
\begin{equation}
\label{eq:second-transfer-spectral-value}
 \lambda_{a,N,\beta}
 =\sup\operatorname{spec}
 \left(P_{N,\beta}\big|_{L^2(\pi_{N,\beta})^{\mathscr G_N}\cap\mathbf1^\perp}\right).
\end{equation}
Then $0<\lambda_{a,N,\beta}<1$ and
\begin{equation}
\label{eq:exact-gap-relations}
 \mathfrak m_{a,N,\beta}=\frac{1-\lambda_{a,N,\beta}}{a},
 \qquad
 m_{a,N,\beta}=-\frac1a\log\lambda_{a,N,\beta}.
\end{equation}
Consequently
\begin{equation}
\label{eq:gap-conversion}
 \mathfrak m_{a,N,\beta}
 =\frac{1-e^{-am_{a,N,\beta}}}{a},
 \qquad
 m_{a,N,\beta}
 =-\frac1a\log\bigl(1-a\mathfrak m_{a,N,\beta}\bigr),
\end{equation}
with $0<a\mathfrak m_{a,N,\beta}<1$. In particular,
\begin{equation}
\label{eq:Poincare-less-physical}
 0<\mathfrak m_{a,N,\beta}\leq m_{a,N,\beta}.
\end{equation}
If $G=\{1\}$, the centered physical space is zero. Its transfer spectrum, the set of physical Rayleigh quotients and the positive physical energy spectrum are empty. Both infima defining the gaps are then $+\infty$ in the extended nonnegative reals, and the finite formulas above do not apply.
\end{theorem}\begin{proof}
The restriction of $P_{N,\beta}$ to the physical mean-zero subspace is compact, self-adjoint, positive, and injective. Since the eigenvalue one is simple, its norm on that subspace is strictly less than one. For $G\ne\{1\}$, take the real part of the character of a spatial plaquette. With the other links set to the identity, varying a single edge changes the holonomy from $1$ to $g\ne1$ since $N\ge2$. Faithfulness and unitarity imply $\operatorname{Re}\chi_\rho(g)<d_\rho$. The plaquette function is continuous and gauge invariant. Full support of the ground-state law therefore gives strictly positive variance. Subtracting its mean produces a nonzero physical vector orthogonal to the vacuum. Injectivity then implies that the norm of the restriction is positive, so the largest non-vacuum physical eigenvalue lies in $(0,1)$.  The variational characterization of the norm of a self-adjoint operator gives
\begin{align}
\mathfrak m_{a,N,\beta}
&=\frac1a\inf_{f\perp\mathbf1}
 \frac{\langle f,(I-P_{N,\beta})f\rangle}{\|f\|^2}
\notag\\
&=\frac1a\left(1-
 \sup_{f\perp\mathbf1}\frac{\langle f,P_{N,\beta}f\rangle}{\|f\|^2}\right)
 =\frac{1-\lambda_{a,N,\beta}}a.
\label{eq:Poincare-spectral-proof}
\end{align}
The ground-state transform is unitary, so $P_{N,\beta}$ and $\widehat T_{N,\beta}$ have the same physical spectrum.  Since $H_{a,N,\beta}=-a^{-1}\log\widehat T_{N,\beta}$, functional calculus maps the largest non-vacuum transfer eigenvalue $\lambda_{a,N,\beta}$ to the smallest positive Hamiltonian eigenvalue, proving the second formula in \eqref{eq:exact-gap-relations}.  Equation \eqref{eq:gap-conversion} follows by eliminating $\lambda_{a,N,\beta}$.  Finally, $1-e^{-x}\leq x$ for $x\geq0$, giving \eqref{eq:Poincare-less-physical}.
For the trivial group, the configuration space is a point and the physical Hilbert space is the vacuum line. This gives the asserted empty sets.
\end{proof}\begin{corollary}[Finite-volume exponential clustering in Euclidean time]
\label{cor:finite-volume-clustering}
Let $A$ and $B$ be bounded gauge-invariant multiplication operators on the one-slice Hilbert space, and write
\begin{equation}
\label{eq:centered-observables}
 \widetilde A=A-\langle\Omega_{N,\beta},A\Omega_{N,\beta}\rangle,
 \qquad
 \widetilde B=B-\langle\Omega_{N,\beta},B\Omega_{N,\beta}\rangle.
\end{equation}
For every integer $n\geq0$,
\begin{equation}
\label{eq:finite-volume-time-clustering}
 \left|
 \langle\Omega_{N,\beta},
 \widetilde A\widehat T_{N,\beta}^n
 \widetilde B\Omega_{N,\beta}\rangle
 \right|
 \leq e^{-an m_{a,N,\beta}}
 \|\widetilde A\Omega_{N,\beta}\|
 \|\widetilde B\Omega_{N,\beta}\|.
\end{equation}
For the trivial group the centered correlation vanishes, so any finite nonnegative rate may be used.
\end{corollary}\begin{proof}
For the trivial group both centered vectors are zero. Otherwise, the centered vectors are orthogonal to the vacuum.  On the vacuum-orthogonal physical subspace, the norm of $\widehat T_{N,\beta}^n$ is $\lambda_{a,N,\beta}^n=e^{-an m_{a,N,\beta}}$.  The estimate follows from the Cauchy-Schwarz inequality.
\end{proof}\begin{remark}[Physical scaling]
\label{rem:physical-scaling-finite}
The quantity $1-\lambda_{a,N,\beta}$ is a dimensionless one-step transfer gap, whereas both $\mathfrak m_{a,N,\beta}$ and $m_{a,N,\beta}$ have the dimensions of inverse length.  A finite continuum mass $m_*>0$ corresponds to
\begin{equation}
\label{eq:small-a-gap-scaling}
 1-\lambda_{a,N,\beta}=a m_*+o(a),
\end{equation}
not to a cutoff-independent positive lower bound on the dimensionless quantity $1-\lambda_{a,N,\beta}$.  The time-normalized form \eqref{eq:transfer-dirichlet-form} is therefore the natural finite-cutoff object for continuum spectral analysis.
\end{remark}

Finite spatial volume automatically gives a positive spectral gap because the transfer operator is compact and its maximal eigenvalue is simple.  The substantive mass-gap problem begins with uniformity: one must prevent $\mathfrak m_{a,N,\beta}$ from collapsing as $N\to\infty$ and then control its scaling as $a\downarrow0$.  Neither compactness nor finite-volume positivity supplies those estimates. The finite-volume transfer construction does not by itself select a unique thermodynamic phase.  Nevertheless, at each fixed lattice spacing and coupling, compactness of the group-valued configuration space yields at least one infinite-volume Gibbs state.  Gauge invariance, translation invariance, and reflection positivity survive along suitably chosen thermodynamic subsequences.  The argument is included because it identifies precisely which conclusions follow from compactness alone and which require the strong-coupling or renormalization-group estimates developed later. Let $E_\infty^+$ be the positively oriented nearest-neighbour edges of $\mathbb Z^4$, and define
\begin{equation}
\label{eq:infinite-config-space}
 \mathscr U_\infty=G^{E_\infty^+}.
\end{equation}
Because $G$ is compact metrizable and $E_\infty^+$ is countable, $\mathscr U_\infty$ is compact metrizable in the product topology.  A local continuous observable is a continuous function depending on finitely many edges.  The local continuous observables form a uniformly dense unital $*$-subalgebra of $C(\mathscr U_\infty)$. For even $L$, let $\mathbb T_L^4=(\mathbb Z/L\mathbb Z)^4$ and let $\mu_{L,\beta}^{\mathrm{per}}$ be the Wilson measure with periodic boundary conditions.  Periodically extend a torus configuration to $\mathbb Z^4$ and denote the resulting push-forward probability measure on $\mathscr U_\infty$ by $\widetilde\mu_{L,\beta}$.  The measures $\widetilde\mu_{L,\beta}$ are invariant under lattice translations, under periodic gauge transformations, and under the standard coordinate reflections of the even torus.\begingroup{}
\Dtopic{technical.6}{Periodic states and the infinite-volume transfer}
\begin{lemma}[Link-reflection positivity on an even periodic torus]
\label{lem:periodic-torus-rp}
Let the spatial volume be the periodic box of side \(N\), let the temporal circumference be \(2M\geq2\), and write \(\mu_{2M,N,\beta}^{\mathrm{per}}\) for the corresponding Wilson measure.  Label the time slices modulo \(2M\), and choose the link reflection whose two cuts are the temporal bonds \((0,1)\) and \((M,M+1)\).  Let \(F\) be a continuous gauge-invariant cylinder function supported in the positive temporal half and disjoint from the two cut bonds.  In the transfer factorization below, assume only that the two complementary unoccupied arcs have total length at least one.  Then
\begin{equation}
 \int(\Theta F)F\,d\mu_{2M,N,\beta}^{\mathrm{per}}\geq0.
 \label{eq:periodic-torus-rp}
\end{equation}
\end{lemma}
\begin{proof}
The eigenvalue formula \eqref{eq:convolution-eigenvalue}, with multiplicity \(d_\pi^2\), and \eqref{eq:character-summability} give
\begin{equation}
 \operatorname{Tr}C_\beta
 =\sum_{\pi\in\widehat G}d_\pi c_\pi(\beta)
 =w_\beta(e)<\infty.
 \label{eq:periodic-single-link-trace}
\end{equation}
Thus the positive single-link convolution is trace class.  Its finite tensor product \(C_{N,\beta}\) is trace class, and the factorization \eqref{eq:transfer-factor-operator} shows that the positive operator \(T_{N,\beta}=M_{m_{N,\beta}}C_{N,\beta}M_{m_{N,\beta}}\) is trace class.  It commutes with the gauge projection \(\Pi_N\), so its restriction \(T=T_{N,\beta}|_{\mathcal H_N^{\mathrm{phys}}}\) is positive and trace class.

Periodic temporal gauge leaves one residual temporal holonomy.  Haar integration over that holonomy is exactly the gauge projection \(\Pi_N\).  Consequently the unnormalized periodic partition function has the form
\begin{equation}
 Z_{2M,N,\beta}^{\mathrm{red}}
 =\operatorname{Tr}(\Pi_NT_{N,\beta}^{2M})
 =\operatorname{Tr}_{\mathrm{phys}}(T^{2M})>0,
 \label{eq:periodic-transfer-partition}
\end{equation}
where the omitted additive Wilson-action constant cancels from normalized expectations.  First work in the uniformly dense algebra obtained, after temporal gauge on the open positive half, from finite sums of ordered products
\begin{equation}
 F(U)=\prod_{j=1}^r f_j(U_{n_j}),
 \qquad
 1\le n_1\le\cdots\le n_r\le M,
 \label{eq:periodic-dense-time-slice-word}
\end{equation}
with continuous one-slice functions \(f_j\), with the finite sum chosen invariant under the residual diagonal spatial gauge action; repeated times are combined by multiplication.  Choose common endpoint times \(n_-\le n_+\) for all summands, inserting the identity at a missing endpoint, so that \(n_1=n_-\) and \(n_r=n_+\) in every word.  Writing \(M_f\) for multiplication by \(f\), first define on the kinematic Hilbert space the bounded operator word
\begin{equation}
 \widetilde X_F
 :=M_{f_r}T_{N,\beta}^{n_r-n_{r-1}}M_{f_{r-1}}\cdots
 T_{N,\beta}^{n_2-n_1}M_{f_1},
 \label{eq:periodic-half-cylinder-word}
\end{equation}
and extend \(F\mapsto\widetilde X_F\) linearly.  Although its individual multiplication factors need not preserve \(\mathcal H_N^{\mathrm{phys}}\), residual gauge invariance of the complete finite sum and gauge covariance of \(T_{N,\beta}\) imply that \(\widetilde X_F\) commutes with \(\Pi_N\).  Hence
\begin{equation}
 X_F:=\widetilde X_F|_{\mathcal H_N^{\mathrm{phys}}}
 \label{eq:periodic-physical-half-cylinder-word}
\end{equation}
is a bounded physical-space operator.  The two arcs through the reflection cuts that join the common endpoint slices of this word to those of its reflected word contain \(k\) and \(\ell\) unoccupied one-slab intervals.  Thus
\begin{equation}
 k+\ell+2(n_r-n_1)=2M,
 \qquad k,\ell\geq0,
 \qquad k+\ell\geq1.
 \label{eq:periodic-transfer-factor-count}
\end{equation}
Reading the circle from either cut places every internal transfer factor in \eqref{eq:periodic-half-cylinder-word}, every reflected internal factor in \(X_F^*\), and all remaining factors in the two powers \(T^k,T^\ell\).  Complex conjugation in \(\Theta\) and reversal of temporal order give \(X_F^*\).  Cyclicity of the trace therefore gives
\begin{align}
 \int(\Theta F)F\,d\mu_{2M,N,\beta}^{\mathrm{per}}
 &=\frac{\operatorname{Tr}_{\mathrm{phys}}
 \left(T^kX_F^*T^\ell X_F\right)}
 {\operatorname{Tr}_{\mathrm{phys}}(T^{2M})}\notag\\
 &=\frac{\left\|T^{\ell/2}X_FT^{k/2}\right\|_{\mathrm{HS}}^2}
 {\operatorname{Tr}_{\mathrm{phys}}(T^{2M})}\geq0.
 \label{eq:periodic-rp-HS-square}
\end{align}
Since \(T\) is bounded, positive, and trace class, \(T^{s/2}\) is Hilbert-Schmidt for every integer \(s\geq1\).  Because \(k+\ell\geq1\), at least one exterior power in \(T^{\ell/2}X_FT^{k/2}\) is Hilbert-Schmidt, while every remaining factor is bounded; hence the displayed Hilbert-Schmidt norm and the trace are finite.  Stone-Weierstrass on the finite product of compact one-slice configuration spaces, followed by gauge averaging, uniformly approximates every continuous local gauge-invariant function by the time-slice algebra in \eqref{eq:periodic-dense-time-slice-word}.  Boundedness of the finite-volume expectation and passage to the uniform limit prove \eqref{eq:periodic-torus-rp}.
\end{proof}
\endgroup{}\begin{theorem}[Existence of an infinite-volume Wilson Gibbs state]
\label{thm:fixed-cutoff-infinite-volume-state}
For every $\beta>0$ there exist an increasing sequence of even integers $L_k\to\infty$ and a Borel probability measure $\mu_{\infty,\beta}$ on $\mathscr U_\infty$ such that
\begin{equation}
\label{eq:local-weak-convergence}
 \lim_{k\to\infty}
 \int F\,d\widetilde\mu_{L_k,\beta}
 =\int F\,d\mu_{\infty,\beta}
\end{equation}
for every local continuous observable $F$.  The limiting measure is invariant under all lattice translations and all compactly supported gauge transformations.  It satisfies the Dobrushin-Lanford-Ruelle equations for the Wilson interaction.  For the link reflection about any fixed coordinate hyperplane, it is reflection positive on the corresponding gauge-invariant positive-time local algebra.
\end{theorem}\begin{proof}
Compactness of $\mathscr U_\infty$ implies compactness of the space of Borel probability measures in the weak topology.  Hence the sequence $\widetilde\mu_{L,\beta}$, restricted to even $L$, has a weakly convergent subsequence.  Denote its limit by $\mu_{\infty,\beta}$.  Weak convergence gives \eqref{eq:local-weak-convergence} because every local continuous observable is continuous on $\mathscr U_\infty$. Let $\tau_y$ be a lattice translation.  Each periodically extended torus measure is translation invariant, so
\begin{equation}
\label{eq:translation-invariance-finite}
 \int F\circ\tau_y\,d\widetilde\mu_{L_k,\beta}
 =\int F\,d\widetilde\mu_{L_k,\beta}
\end{equation}
for every local continuous $F$.  Passing to the limit proves translation invariance of $\mu_{\infty,\beta}$. Let $g$ be a compactly supported gauge transformation on $\mathbb Z^4$, and let $F$ be local.  For all sufficiently large $L_k$, the supports of $F$ and $g$ embed in a single fundamental cell without overlap with its periodic translates.  Extend $g$ periodically to the torus.  Gauge invariance of the finite-volume measure gives
\begin{equation}
\label{eq:gauge-invariance-local-limit}
 \int F(g\cdot U)\,d\widetilde\mu_{L_k,\beta}(U)
 =\int F(U)\,d\widetilde\mu_{L_k,\beta}(U).
\end{equation}
Both sides are integrals of local continuous functions, so the identity passes to the limit.  Compactly supported gauge invariance follows. We next verify the DLR property.  Let $\Delta$ be a finite set of edges and let $\gamma_\Delta(\cdot\mid U_{\Delta^c})$ denote the finite-volume Gibbs kernel obtained by retaining exactly those plaquette interactions that contain at least one edge of $\Delta$, while holding the exterior configuration fixed.  Since the interaction has finite range and is continuous, $\gamma_\Delta F$ is a bounded continuous local function whenever $F$ is local and continuous.  For all sufficiently large $L_k$, the torus does not identify distinct edges in the finite interaction neighbourhood of $\Delta$.  The finite torus Gibbs measure then satisfies the conditional identity
\begin{equation}
\label{eq:finite-DLR}
 \int F\,d\widetilde\mu_{L_k,\beta}
 =\int \gamma_\Delta F\,d\widetilde\mu_{L_k,\beta}.
\end{equation}
Passing to the weak limit yields
\begin{equation}
\label{eq:infinite-DLR}
 \int F\,d\mu_{\infty,\beta}
 =\int \gamma_\Delta F\,d\mu_{\infty,\beta},
\end{equation}
which is the DLR equation.  This compact-spin existence argument is a special case of the general Gibbs-measure construction described in \cite{Georgii2011}. \begingroup{}Finally, fix a link-reflection plane and a continuous gauge-invariant positive-time local cylinder function $F$.  For all sufficiently large even $L_k$, the support of $F$ and its reflection lie in a region of the torus on which the standard reflection is unambiguous, and the complementary arc through the distant cut contains an unoccupied slab.  The periodic-torus factorization in \Cref{lem:periodic-torus-rp} gives
\begin{equation}
\label{eq:finite-rp-limit}
 \int(\Theta F)F\,d\widetilde\mu_{L_k,\beta}\geq0.
\end{equation}
The integrand is local and continuous.  Passing to the weak limit proves reflection positivity of $\mu_{\infty,\beta}$ on the gauge-invariant positive-time local algebra.\endgroup{}
\end{proof}
\newpage
\begin{corollary}[Fixed-cutoff Osterwalder-Schrader Hilbert space]
\label{cor:fixed-cutoff-OS-infinite}
Every infinite-volume state obtained in \Cref{thm:fixed-cutoff-infinite-volume-state} determines, by the discrete Osterwalder-Schrader construction on the gauge-invariant positive-time local algebra, a Hilbert space $\mathcal H_{a,\beta}^{\mathrm{OS}}$, a cyclic vacuum vector, and a positive self-adjoint contraction implementing one-step Euclidean time translation.  On $(\ker T)^\perp$, where $T$ denotes this contraction, spectral calculus defines a nonnegative self-adjoint operator $-a^{-1}\log T$. Its exponential represents $T$ on the whole Hilbert space if and only if $\ker T=0$.  No uniqueness of the infinite-volume state, uniqueness of the vacuum, or positive infinite-volume spectral gap follows from compactness alone.
\end{corollary}\begin{proof}
Translation invariance and reflection positivity give a positive semidefinite Osterwalder-Schrader form on the gauge-invariant positive-time local algebra.  Quotienting by its null space and completing yields $\mathcal H_{a,\beta}^{\mathrm{OS}}$.  The lattice support property and link reflection give a self-adjoint contraction for a one-step time shift. Positivity of the contraction follows from the shifted reflection pairing about the intervening time slice. At finite volume, conditioning on the boundary slices writes this pairing as an integral of a squared modulus, and the local limit preserves the inequality on continuous cylinders. Density extends positivity to the Hilbert space \cite{Klein1978,r12}. On the support of $T$, cutoffs to $[\varepsilon,1]$ give a dense domain for its logarithm. Conversely, $e^{-aH}$ is injective for self-adjoint $H$. Compactness alone gives neither phase uniqueness nor a uniform gap.
\end{proof}\begin{remark}[What remains beyond the finite-cutoff construction]
\label{rem:finite-cutoff-limitations}
The section establishes the exact regulated theory, its physical one-slice Hilbert space, reflection positivity, transfer Hamiltonian, finite-volume vacuum, ground-state Markov geometry, and the existence of fixed-cutoff infinite-volume states.  It does not establish a lower bound on $\mathfrak m_{a,N,\beta}$ that is uniform in $N$, it does not control the weak-coupling scaling trajectory as $a\downarrow0$, and it does not identify a nontrivial continuum limit.  Those are independent analytic obligations.  The role of the present construction is to provide the exact operator and Dirichlet-form objects on which the later strong-coupling, renormalization-group, and spectral-convergence arguments must act.
\end{remark}

\section{Orbit geometry and invariant Laplacians}
\label{ch:equivariant-expanded}
\bookmark[level=1,dest=appendix.D]{Appendix D. Orbit geometry and invariant Laplacians}
\begingroup
\topic{guide.4}{Comparison with the orbit-space Laplacian}
\hypertarget{proof.rev.topic.2.1}{}\sresult{theorem.4.33}{Theorem S4.33 (comparison on a controlled subspace).}
Let $L=L_w^{\rm inv}$ be the nonnegative invariant weighted Laplacian, with constant zero mode and form bound $Q_w[f]\ge\lambda_1\|f\|^2$ on its orthogonal complement. For $0\le P\le I$, $P1=1$, put $t_{a,P}[f]=a^{-1}\langle f,(I-P)f\rangle$. Suppose that on a specified mean-zero subspace of the form domain

\begin{equation*}
 t_{a,P}[f]\ge c Q_w[f]-\varepsilon\|f\|^2,\qquad c>0. \tag{\stagdest{equation.4.113}S4.113}\label{proof.folio:equation.4.113}
\end{equation*}
Then on that subspace

\begin{equation*}
 t_{a,P}[f]\ge(c\lambda_1-\varepsilon)\|f\|^2. \tag{\stagdest{equation.4.114}S4.114}\label{proof.folio:equation.4.114}
\end{equation*}
Substitute the lower bound for $Q_w$. A finite spectral band is a possible domain. On an infinite-dimensional sector with compact resolvent the unit eigenvectors with eigenvalues $\lambda_j\to\infty$ would require $a^{-1}\ge c\lambda_j-\varepsilon$. The unbounded comparison cannot hold on the whole sector in that case.

\sresult{theorem.4.34}{Theorem S4.34 (bounded heat-semigroup comparison).}
There is a full-space version using the bounded heat step. If at physical time $\tau>0$

\begin{equation*}
 I-P\ge\kappa(I-e^{-\tau L}),\qquad \kappa>0, \tag{\stagdest{equation.4.116}S4.116}\label{proof.folio:equation.4.116}
\end{equation*}
then the spectral measure of every mean-zero invariant $f\in L^2(d\pi)$ is supported for $L$ in $[\lambda_1,\infty)$, and hence

\begin{equation*}
 t_{a,P}[f]\ge \frac{\kappa}{a}(1-e^{-\tau\lambda_1})\|f\|^2. \tag{\stagdest{equation.4.117}S4.117}\label{proof.folio:equation.4.117}
\end{equation*}
Uniformity along a family requires a positive lower bound on this last coefficient in physical units, for the law and the transfer operator actually used.

\endgroup
\Dtopic{full.4}{The orbit space and the invariant energy form}
The purpose of this section is to develop the finite-dimensional spectral geometry of a lattice gauge configuration space in a form that remains valid at reducible configurations and therefore does not require a global gauge slice.  The basic geometric object is the smooth compact manifold obtained by assigning one group element to each oriented edge of a finite connected graph.  The lattice gauge group acts smoothly and isometrically, but the action is not free.  Its stabilizers are determined by holonomy centralizers, the orbit space is singular, and the rank of the infinitesimal gauge action changes only when the stabilizer dimension changes; a change of orbit type need not change that rank.  These features are not defects of the formulation; they are the finite-dimensional geometric content of gauge symmetry and must be retained in any argument that aims to control zero modes uniformly. The treatment below is entirely equivariant.  Gauge directions are described by the differential of the group action, physical tangent directions are their orthogonal complements, and the Moore-Penrose inverse of the covariant graph Laplacian produces the corresponding spectral projections on each constant-rank stratum.  A spanning-tree reduction gives an explicit homeomorphism between the gauge-orbit space and a simultaneous-conjugation quotient.  This reduction provides a concrete holonomy description of all stabilizers and makes the source of quotient singularities transparent.  The general orbit-type stratification then follows from the slice theorem for compact transformation groups \cite{Palais1961,Bredon1972}; analogous stratifications for continuum gauge connections were developed in \cite{KondrackiRogulski1986}.

The use of equivariant geometry rather than a global gauge section is also consonant with the global obstruction identified by Singer \cite{Singer1978}. A second objective is to distinguish two notions that are often conflated.  The covariant derivative defining infinitesimal gauge directions is a genuine linear map from vertex fields to edge fields.  By contrast, the next covariant derivative in a curved background does not form a cochain complex with the first one: its composition with the infinitesimal gauge map is the adjoint action of the plaquette curvature.  Consequently, the usual three-term orthogonal Hodge decomposition is available only when the relevant composition vanishes.  The correct decomposition in a general background is the vertical-horizontal splitting associated with the infinitesimal group action, together with a curved Hodge identity that keeps the curvature obstruction explicit. The final part of the section develops gauge-invariant Sobolev and Dirichlet-form calculus on the smooth configuration manifold.  Smooth invariant functions are dense in every invariant Sobolev space, their gradients are horizontal, and a smooth positive invariant density defines a weighted Laplacian with compact resolvent on the physical subspace.  The corresponding finite-volume Poincar\'e constant admits a gauge-invariant Cheeger lower bound.  These results provide a precise spectral-geometric language for comparison with the exact transfer Dirichlet form constructed at finite cutoff.  No identification of that nonlocal transfer form with a local Laplace-Beltrami form is assumed.  Instead, exact abstract comparison principles are proved, so that every later use of differential geometry must enter through an explicit, quantitatively verified form inequality.

Let \(\Gamma=(V,E)\) be a finite connected graph without self-loops.  The set \(E\) contains one orientation of every unoriented edge.  If \(e\in E\), its source and target are denoted by \(s(e)\) and \(t(e)\), and the oppositely oriented edge is denoted by \(\bar e\).  A path is a finite sequence of oriented edges for which consecutive endpoints agree.  Whenever a path traverses \(e\) in the opposite direction, the corresponding group variable is interpreted as the inverse of the variable assigned to \(e\). Let \(G\) be a compact connected Lie group with Lie algebra \(\mathfrak g\).  Fix an \(\operatorname{Ad}G\)-invariant positive-definite inner product \(\langle\cdot,\cdot\rangle_{\mathfrak g}\) on \(\mathfrak g\).  Such an inner product exists because averaging any positive-definite inner product over normalized Haar measure produces an invariant one.  The edge configuration space and the lattice gauge group are
\begin{equation}
\label{eq:ch3-config-gauge-spaces}
 \mathscr A_\Gamma=G^E,
 \qquad
 \mathscr K_\Gamma=G^V.
\end{equation}
The normalized product Haar measures are denoted by \(d\nu_\Gamma\) and \(dh\), respectively.  The product of the bi-invariant metrics determined by \(\langle\cdot,\cdot\rangle_{\mathfrak g}\) makes \(\mathscr A_\Gamma\) a compact connected Riemannian manifold.\Dtopic{technical.7}{Gauge orbits and stabilizers}
\begin{definition}[Gauge action]
\label{def:ch3-gauge-action}
For \(h=(h_v)_{v\in V}\in\mathscr K_\Gamma\) and \(U=(U_e)_{e\in E}\in\mathscr A_\Gamma\), the gauge transform of \(U\) is
\begin{equation}
\label{eq:ch3-gauge-action}
 (h\cdot U)_e=h_{s(e)}U_eh_{t(e)}^{-1}.
\end{equation}
For the reversed edge, one sets \(U_{\bar e}=U_e^{-1}\), so that \eqref{eq:ch3-gauge-action} is compatible with orientation reversal.
\end{definition}\begin{proposition}[Smoothness, isometry, and the ineffective center]
\label{prop:ch3-action-properties}
The action \eqref{eq:ch3-gauge-action} is smooth, isometric, and preserves \(d\nu_\Gamma\).  If \(E=\varnothing\), the kernel is all of \(\mathscr K_\Gamma\) and the effective group is trivial. If \(E\ne\varnothing\), the kernel is the diagonally embedded center
\begin{equation}
\label{eq:ch3-action-kernel}
 Z_\Delta(G)=\{(z)_{v\in V}:z\in Z(G)\}\subset\mathscr K_\Gamma.
\end{equation}
In the latter case the effective gauge group is \(\mathscr K_\Gamma/Z_\Delta(G)\).
\end{proposition}\begin{proof}
For a fixed edge \(e\), the map \(U_e\mapsto h_{s(e)}U_eh_{t(e)}^{-1}\) is the composition of a left translation and a right translation.  Both are smooth isometries for a bi-invariant metric and preserve normalized Haar measure.  Taking products over the edges proves the first assertion, with joint smoothness following from multiplication and inversion in \(G\). For an edgeless graph the configuration space is a point. Now let \(E\ne\varnothing\). Suppose that \(h\in\mathscr K_\Gamma\) acts trivially on every configuration.  Apply \eqref{eq:ch3-gauge-action} to the configuration for which every edge variable is the identity.  One obtains \(h_{s(e)}h_{t(e)}^{-1}=1\) for every edge.  Since \(\Gamma\) is connected, all \(h_v\) are equal to a common element \(z\in G\).  Now vary a single edge variable while keeping all other edge variables fixed at the identity.  Triviality of the action gives \(zU_ez^{-1}=U_e\) for every \(U_e\in G\), hence \(z\in Z(G)\).  Conversely, every diagonally embedded central element acts trivially.  This proves \eqref{eq:ch3-action-kernel}.
\end{proof}\begin{proposition}[Topology of the orbit space]
\label{prop:ch3-quotient-compact-Hausdorff}
The orbit space \(\mathscr A_\Gamma/\mathscr K_\Gamma\), endowed with the quotient topology, is compact and Hausdorff.  The quotient map
\begin{equation}
\label{eq:ch3-quotient-map}
 \pi_\Gamma:\mathscr A_\Gamma\longrightarrow \mathscr A_\Gamma/\mathscr K_\Gamma
\end{equation}
is closed.
\end{proposition}\begin{proof}
Compactness follows because \(\pi_\Gamma\) is continuous and \(\mathscr A_\Gamma\) is compact.  To prove the Hausdorff property, consider the orbit equivalence relation
\begin{equation}
\label{eq:ch3-orbit-relation}
 \mathscr R=\{(U,h\cdot U):U\in\mathscr A_\Gamma,\ h\in\mathscr K_\Gamma\}
 \subset \mathscr A_\Gamma\times\mathscr A_\Gamma.
\end{equation}
It is the image of the compact space \(\mathscr A_\Gamma\times\mathscr K_\Gamma\) under the continuous map \((U,h)\mapsto(U,h\cdot U)\), and is therefore compact and hence closed.  A compact Hausdorff space modulo a closed equivalence relation has Hausdorff quotient.  Finally, if \(C\subset\mathscr A_\Gamma\) is closed, then \(C\) is compact, so its saturation \(\mathscr K_\Gamma\cdot C\) is the continuous image of the compact space \(\mathscr K_\Gamma\times C\) and is therefore closed.  Since \(\pi_\Gamma^{-1}(\pi_\Gamma(C))=\mathscr K_\Gamma\cdot C\), the defining property of the quotient topology implies that \(\pi_\Gamma(C)\) is closed.
\end{proof}The quotient can be described explicitly by fixing a spanning tree.  This is not a global smooth gauge fixing; it is a continuous algebraic reduction of a finite graph, and the residual simultaneous conjugation retains every stabilizer.\begin{definition}[Tree transport and fundamental holonomies]
\label{def:ch3-tree-holonomy}
Choose a root \(o\in V\) and a spanning tree \(T\subset E\).  For each vertex \(v\), let \(\tau_v\) be the unique path in the unoriented tree from \(o\) to \(v\), and let
\begin{equation}
\label{eq:ch3-tree-transport}
 P_v(U)=\operatorname{Hol}_U(\tau_v)\in G,
 \qquad P_o(U)=1.
\end{equation}
For every chord \(e\in E\setminus T\), define the based fundamental holonomy
\begin{equation}
\label{eq:ch3-fundamental-holonomy}
 q_e(U)=P_{s(e)}(U)U_eP_{t(e)}(U)^{-1}.
\end{equation}
The number of chords is
\begin{equation}
\label{eq:ch3-cycle-rank}
 r=|E|-|V|+1,
\end{equation}
which is the first Betti number of the connected graph.
\end{definition}\begin{lemma}[Gauge covariance of tree transport]
\label{lem:ch3-tree-transport-covariance}
For every \(h\in\mathscr K_\Gamma\), \(U\in\mathscr A_\Gamma\), and \(v\in V\),
\begin{equation}
\label{eq:ch3-tree-transport-covariance}
 P_v(h\cdot U)=h_oP_v(U)h_v^{-1}.
\end{equation}
Consequently,
\begin{equation}
\label{eq:ch3-q-covariance}
 q_e(h\cdot U)=h_oq_e(U)h_o^{-1}
\end{equation}
for every chord \(e\).
\end{lemma}\begin{proof}
For any path \(\gamma\) from a vertex \(x\) to a vertex \(y\), multiplication of the transformed edge variables along the path produces cancellation of the gauge factors at all intermediate vertices, giving
\begin{equation}
\label{eq:ch3-path-holonomy-covariance}
 \operatorname{Hol}_{h\cdot U}(\gamma)
 =h_x\operatorname{Hol}_U(\gamma)h_y^{-1}.
\end{equation}
Taking \(x=o\), \(y=v\), and \(\gamma=\tau_v\) yields \eqref{eq:ch3-tree-transport-covariance}.  Substituting \eqref{eq:ch3-tree-transport-covariance} and \eqref{eq:ch3-gauge-action} into \eqref{eq:ch3-fundamental-holonomy} gives
\begin{align}
 q_e(h\cdot U)
 &=h_oP_{s(e)}(U)h_{s(e)}^{-1}
   h_{s(e)}U_eh_{t(e)}^{-1}
   h_{t(e)}P_{t(e)}(U)^{-1}h_o^{-1} \notag\\
 &=h_oq_e(U)h_o^{-1},
\end{align}
which is \eqref{eq:ch3-q-covariance}.
\end{proof}\begin{theorem}[Spanning-tree model of the gauge-orbit space]
\label{thm:ch3-tree-quotient-model}
Let \(G\) act diagonally on \(G^r\) by simultaneous conjugation.  The map
\begin{equation}
\label{eq:ch3-q-map}
 q:\mathscr A_\Gamma\longrightarrow G^r,
 \qquad
 q(U)=(q_e(U))_{e\in E\setminus T},
\end{equation}
induces a homeomorphism
\begin{equation}
\label{eq:ch3-quotient-homeomorphism}
 \overline q:\mathscr A_\Gamma/\mathscr K_\Gamma
 \xrightarrow{\ \cong\ }G^r/\operatorname{Ad}G.
\end{equation}
Every gauge orbit contains a representative for which all tree-edge variables are equal to the identity, and two such representatives lie in the same gauge orbit if and only if their chord variables are simultaneously conjugate.
\end{theorem}\begin{proof}
For \(U\in\mathscr A_\Gamma\), define \(g(U)\in\mathscr K_\Gamma\) by
\begin{equation}
\label{eq:ch3-tree-gauge-transformation}
 g(U)_v=P_v(U).
\end{equation}
If \(e\in T\), the unique tree paths from the root to \(s(e)\) and \(t(e)\) differ by the edge \(e\), traversed in one of its two orientations.  In either case,
\begin{equation}
\label{eq:ch3-tree-edge-identity}
 P_{s(e)}(U)U_eP_{t(e)}(U)^{-1}=1.
\end{equation}
Hence \(g(U)\cdot U\) is the identity on all tree edges.  On a chord \(e\), the transformed variable is exactly \(q_e(U)\). Equation \eqref{eq:ch3-q-covariance} shows that \(q\) maps gauge-equivalent configurations to simultaneously conjugate tuples and therefore induces a continuous map \(\overline q\) between the quotient spaces.  The induced map is surjective: given a tuple \((x_e)_{e\notin T}\in G^r\), assign the identity to every tree edge and assign \(x_e\) to the corresponding chord.  For this configuration all tree transports are the identity and \(q_e=x_e\). To prove injectivity, suppose that \(q(U')=kq(U)k^{-1}\) for some \(k\in G\), where the conjugation is simultaneous in all chord components.  Gauge-transform \(U\) and \(U'\) by \(g(U)\) and \(g(U')\), respectively.  The resulting configurations are both the identity on the tree, and their chord variables differ by conjugation with the constant gauge transformation \((k)_{v\in V}\).  They are therefore gauge equivalent.  It follows that \(U\) and \(U'\) lie in the same gauge orbit. Both source and target of \(\overline q\) are compact Hausdorff spaces by \Cref{prop:ch3-quotient-compact-Hausdorff}, applied also to the conjugation action of the compact group \(G\) on \(G^r\).  A continuous bijection from a compact space to a Hausdorff space is a homeomorphism, proving \eqref{eq:ch3-quotient-homeomorphism}.
\end{proof}\begin{definition}[Stabilizer and holonomy centralizer]
\label{def:ch3-stabilizer-centralizer}
The stabilizer of \(U\in\mathscr A_\Gamma\) is
\begin{equation}
\label{eq:ch3-stabilizer}
 (\mathscr K_\Gamma)_U
 =\{h\in\mathscr K_\Gamma:h\cdot U=U\}.
\end{equation}
For a tuple \(x=(x_1,\ldots,x_r)\in G^r\), its simultaneous centralizer is
\begin{equation}
\label{eq:ch3-simultaneous-centralizer}
 Z_G(x)=\{k\in G:kx_jk^{-1}=x_j\text{ for every }j\}.
\end{equation}
\end{definition}\begin{proposition}[Stabilizers are holonomy centralizers]
\label{prop:ch3-stabilizer-holonomy-centralizer}
Let \(U\in\mathscr A_\Gamma\).  After conjugation in \(\mathscr K_\Gamma\), its stabilizer is the diagonal embedding of \(Z_G(q(U))\).  In particular,
\begin{equation}
\label{eq:ch3-stabilizer-isomorphism}
 (\mathscr K_\Gamma)_U\cong Z_G(q(U)).
\end{equation}
The orbit dimension is
\begin{equation}
\label{eq:ch3-orbit-dimension}
 \dim(\mathscr K_\Gamma\cdot U)
 =|V|\dim G-\dim Z_G(q(U)).
\end{equation}
\end{proposition}\begin{proof}
Replace \(U\) by its tree-gauge representative \(\widetilde U=g(U)\cdot U\).  Conjugating a point by a group element conjugates its stabilizer, so it is enough to compute \((\mathscr K_\Gamma)_{\widetilde U}\).  If \(h\) stabilizes \(\widetilde U\), then for every tree edge \(e\) one has
\begin{equation}
 h_{s(e)}h_{t(e)}^{-1}=1.
\end{equation}
Connectivity of the tree implies that \(h_v=k\) is independent of \(v\).  On a chord \(e\), the stabilizer condition becomes \(kq_e(U)k^{-1}=q_e(U)\).  Thus \(k\in Z_G(q(U))\).  Conversely, every constant gauge transformation with value in \(Z_G(q(U))\) stabilizes the tree-gauge representative.  This proves \eqref{eq:ch3-stabilizer-isomorphism}.  The dimension formula follows from the standard identity \(\dim(K\cdot x)=\dim K-\dim K_x\) for a smooth Lie-group action.
\end{proof}The quotient singularities are therefore controlled entirely by jumps in simultaneous centralizers.  A configuration is often called irreducible when its stabilizer is as small as the diagonal center permits on a graph with an edge, namely when \(Z_G(q(U))=Z(G)\).  This terminology is useful but is not needed for the results below.\begin{theorem}[Orbit-type stratification]
\label{thm:ch3-orbit-type-stratification}
For a closed subgroup \(H\subset\mathscr K_\Gamma\), let
\begin{equation}
\label{eq:ch3-orbit-type-set}
 (\mathscr A_\Gamma)_{(H)}
 =\{U\in\mathscr A_\Gamma:(\mathscr K_\Gamma)_U
 \text{ is conjugate to }H\}.
\end{equation}
Each nonempty set \((\mathscr A_\Gamma)_{(H)}\) is a smooth locally closed submanifold.  Only finitely many orbit types occur.  Since \(\mathscr A_\Gamma\) is connected, there is a unique principal orbit type whose stratum is open and dense.  The quotient decomposes into smooth strata
\begin{equation}
\label{eq:ch3-quotient-strata}
 (\mathscr A_\Gamma)_{(H)}/\mathscr K_\Gamma,
\end{equation}
and each point has a neighborhood modeled by a quotient of a linear slice by its compact stabilizer.
\end{theorem}\begin{proof}
The gauge group \(\mathscr K_\Gamma\) is compact, and its action on the smooth manifold \(\mathscr A_\Gamma\) is smooth by \Cref{prop:ch3-action-properties}.  A compact-group action is proper.  The slice theorem for proper Lie-group actions therefore supplies, at each \(U\), a stabilizer-invariant linear slice in the normal space to the orbit and an equivariant tubular neighborhood of the orbit.  The orbit-type conclusions, finiteness on a compact manifold, and existence of a unique principal type on a connected manifold are the standard consequences of the slice theorem established in \cite{Palais1961,Bredon1972}.  Every hypothesis of those results has been verified here: the acting group is a compact Lie group, the configuration space is a finite-dimensional smooth manifold, and the action is smooth and proper.  The quotient-stratum statement follows by dividing each orbit-type submanifold by the constant-rank orbit foliation.  The local quotient model is the quotient of the normal slice by the stabilizer action.
\end{proof}
The product metric identifies the tangent space of \(\mathscr A_\Gamma\) with an edge-cochain space.  We use right trivialization: a tangent vector \(\dot U_e\in T_{U_e}G\) is represented by \(X_e=\dot U_eU_e^{-1}\in\mathfrak g\).  Set
\begin{equation}
\label{eq:ch3-cochain-spaces}
 C^0_\Gamma(\mathfrak g)=\mathfrak g^V,
 \qquad
 C^1_\Gamma(\mathfrak g)=\mathfrak g^E,
\end{equation}
with the Hilbert inner products obtained by summing \(\langle\cdot,\cdot\rangle_{\mathfrak g}\) over vertices and edges.\Dtopic{technical.8}{Vertical and horizontal variations}
\begin{definition}[Infinitesimal gauge operator]
\label{def:ch3-infinitesimal-gauge-operator}
For \(U\in\mathscr A_\Gamma\), define
\begin{equation}
\label{eq:ch3-DU-definition}
 D_U:C^0_\Gamma(\mathfrak g)\longrightarrow C^1_\Gamma(\mathfrak g),
 \qquad
 (D_U\xi)_e=\xi_{s(e)}-\operatorname{Ad}_{U_e}\xi_{t(e)}.
\end{equation}
Its adjoint is denoted by \(D_U^*\), and the covariant vertex Laplacian is
\begin{equation}
\label{eq:ch3-vertex-laplacian}
 \Delta_U^{(0)}=D_U^*D_U.
\end{equation}
\end{definition}\begin{proposition}[Differential of the gauge action and adjoint formula]
\label{prop:ch3-DU-action-adjoint}
The map \(D_U\) is the differential at the identity of the orbit map
\begin{equation}
 \mathscr K_\Gamma\longrightarrow\mathscr A_\Gamma,
 \qquad h\longmapsto h\cdot U,
\end{equation}
expressed in right trivialization.  Its adjoint is
\begin{equation}
\label{eq:ch3-DU-adjoint}
 (D_U^*X)_v
 =\sum_{s(e)=v}X_e
 -\sum_{t(e)=v}\operatorname{Ad}_{U_e^{-1}}X_e.
\end{equation}
Consequently,
\begin{equation}
\label{eq:ch3-vertex-laplacian-explicit}
 (\Delta_U^{(0)}\xi)_v
 =\deg(v)\xi_v
 -\sum_{s(e)=v}\operatorname{Ad}_{U_e}\xi_{t(e)}
 -\sum_{t(e)=v}\operatorname{Ad}_{U_e^{-1}}\xi_{s(e)}.
\end{equation}
\end{proposition}\begin{proof}
Let \(h_v(t)=\exp(t\xi_v)\).  Differentiating \eqref{eq:ch3-gauge-action} at \(t=0\) gives
\begin{equation}
 \frac{d}{dt}\bigg|_{t=0}(h(t)\cdot U)_e
 =\xi_{s(e)}U_e-U_e\xi_{t(e)}.
\end{equation}
Right multiplication by \(U_e^{-1}\) produces \(\xi_{s(e)}-\operatorname{Ad}_{U_e}\xi_{t(e)}\), proving the first assertion. For \(\xi\in C^0_\Gamma(\mathfrak g)\) and \(X\in C^1_\Gamma(\mathfrak g)\), invariance of the inner product yields
\begin{align}
 \langle D_U\xi,X\rangle_{C^1}
 &=\sum_{e\in E}\langle\xi_{s(e)},X_e\rangle_{\mathfrak g}
 -\sum_{e\in E}\langle\operatorname{Ad}_{U_e}\xi_{t(e)},X_e\rangle_{\mathfrak g}\notag\\
 &=\sum_{v\in V}\left\langle\xi_v,
 \sum_{s(e)=v}X_e-
 \sum_{t(e)=v}\operatorname{Ad}_{U_e^{-1}}X_e
 \right\rangle_{\mathfrak g}.
\end{align}
This is \eqref{eq:ch3-DU-adjoint}.  Substituting \(X=D_U\xi\) into that formula gives \eqref{eq:ch3-vertex-laplacian-explicit}.
\end{proof}\begingroup{}The kernel of \(D_U\) is the Lie algebra of the stabilizer, so \eqref{eq:ch3-orbit-dimension} and \Cref{prop:ch3-DU-action-adjoint} give
\begin{equation}
 \operatorname{rank}D_U
 =|V|\dim G-\dim Z_G(q(U)).
 \label{eq:ch3-rank-centralizer-dimension}
\end{equation}
Thus orbit type determines rank, whereas rank records only stabilizer dimension.  Fixed-rank level sets can contain several orbit types and are unions of orbit-type strata.  For \(G=SO(3)\) and at least two chords, a generic pair of chord holonomies has trivial simultaneous centralizer, whereas \((R_x(\pi),R_y(\pi))\) has the Klein-four simultaneous centralizer.  The stabilizers are nonconjugate but both zero-dimensional, so the corresponding infinitesimal gauge operators have equal rank.\endgroup{}\begin{theorem}[Holonomy characterization of infinitesimal stabilizers]
\label{thm:ch3-holonomy-zero-modes}
\label{lem:holonomy-kernel}
For \(\xi\in C^0_\Gamma(\mathfrak g)\), the following statements are equivalent:
\begin{equation}
\label{eq:ch3-zero-mode-equivalence}
 D_U\xi=0,
 \qquad
 \Delta_U^{(0)}\xi=0.
\end{equation}
Fix a root \(o\).  These conditions hold if and only if
\begin{equation}
\label{eq:ch3-zero-mode-transport}
 \xi_v=\operatorname{Ad}_{P_v(U)^{-1}}\xi_o
\end{equation}
for every vertex and
\begin{equation}
\label{eq:ch3-zero-mode-centralizer}
 \operatorname{Ad}_{q_e(U)}\xi_o=\xi_o
\end{equation}
for every chord.  Thus evaluation at the root identifies \(\ker D_U\) with the Lie algebra of \(Z_G(q(U))\), and
\begin{equation}
\label{eq:ch3-kernel-stabilizer-lie-algebra}
 \ker\Delta_U^{(0)}=\ker D_U
 =\operatorname{Lie}((\mathscr K_\Gamma)_U).
\end{equation}
\end{theorem}\begin{proof}
Since \(\Delta_U^{(0)}=D_U^*D_U\),
\begin{equation}
\label{eq:ch3-laplacian-energy-identity}
 \langle\xi,\Delta_U^{(0)}\xi\rangle_{C^0}
 =\|D_U\xi\|_{C^1}^2.
\end{equation}
This proves the equivalence in \eqref{eq:ch3-zero-mode-equivalence}. If \(D_U\xi=0\), then for every oriented edge \(e:x\to y\),
\begin{equation}
\label{eq:ch3-edge-parallel-transport}
 \xi_y=\operatorname{Ad}_{U_e^{-1}}\xi_x.
\end{equation}
Iteration along the tree path \(\tau_v\) gives \eqref{eq:ch3-zero-mode-transport}.  Applying the same relation around the fundamental loop associated with a chord yields \eqref{eq:ch3-zero-mode-centralizer}.  Conversely, if \eqref{eq:ch3-zero-mode-transport} and \eqref{eq:ch3-zero-mode-centralizer} hold, the edge relation \eqref{eq:ch3-edge-parallel-transport} holds on the tree by construction and on every chord by the centralizer condition.  Hence \(D_U\xi=0\). The Lie algebra of the stabilizer is the kernel of the differential of the orbit map.  By \Cref{prop:ch3-DU-action-adjoint}, that differential is \(D_U\).  The final identity therefore follows, and the root evaluation identifies the kernel with the simultaneous centralizer Lie algebra by \eqref{eq:ch3-zero-mode-centralizer}.
\end{proof}\begin{corollary}[Coordinate-constant fields]
\label{cor:ch3-coordinate-constant-fields}
A coordinate-constant field \(\xi_v=X\) lies in \(\ker D_U\) if and only if
\begin{equation}
\label{eq:ch3-coordinate-constant-condition}
 \operatorname{Ad}_{U_e}X=X
\end{equation}
for every edge.  In particular, coordinate constancy alone does not characterize the zero modes of \(\Delta_U^{(0)}\).
\end{corollary}\begin{proof}
Substitution of \(\xi_v=X\) into \eqref{eq:ch3-DU-definition} gives \((D_U\xi)_e=X-\operatorname{Ad}_{U_e}X\), from which the statement follows.
\end{proof}\begin{definition}[Vertical and horizontal spaces]
\label{def:ch3-vertical-horizontal}
The vertical and horizontal tangent spaces at \(U\), expressed in right trivialization, are
\begin{equation}
\label{eq:ch3-vertical-horizontal}
 \mathcal V_U=\operatorname{Ran}D_U,
 \qquad
 \mathcal H_U=\ker D_U^*.
\end{equation}
Let \(\Pi_U^0\) be the orthogonal projection in \(C^0_\Gamma(\mathfrak g)\) onto \(\ker\Delta_U^{(0)}\).  Define the Green operator by
\begin{equation}
\label{eq:ch3-green-operator}
 G_U=\left(\Delta_U^{(0)}\big|_{(\ker\Delta_U^{(0)})^\perp}\right)^{-1}
 (I-\Pi_U^0),
\end{equation}
where \(G_U\) is understood to vanish on the kernel.
\end{definition}\begin{theorem}[Intrinsic vertical-horizontal decomposition]
\label{thm:ch3-vertical-horizontal-decomposition}
\label{thm:hodge}
For every \(U\in\mathscr A_\Gamma\),
\begin{equation}
\label{eq:ch3-C1-splitting}
 C^1_\Gamma(\mathfrak g)=\mathcal V_U\oplus\mathcal H_U
 =\operatorname{Ran}D_U\oplus\ker D_U^*.
\end{equation}
The orthogonal projections are
\begin{equation}
\label{eq:ch3-vertical-horizontal-projections}
 P_U^{\mathrm V}=D_UG_UD_U^*,
 \qquad
 P_U^{\mathrm H}=I-D_UG_UD_U^*.
\end{equation}
Moreover,
\begin{equation}
\label{eq:ch3-C0-splitting}
 C^0_\Gamma(\mathfrak g)=\ker D_U\oplus\operatorname{Ran}D_U^*.
\end{equation}
\end{theorem}\begin{proof}
For every linear map between finite-dimensional Hilbert spaces, \((\operatorname{Ran}D_U)^\perp=\ker D_U^*\).  This proves \eqref{eq:ch3-C1-splitting}.  The corresponding identity for the adjoint gives \((\ker D_U)^\perp=\operatorname{Ran}D_U^*\), proving \eqref{eq:ch3-C0-splitting}. The operator \(D_UG_UD_U^*\) is self-adjoint and has range contained in \(\operatorname{Ran}D_U\).  If \(X=D_U\xi\), decompose \(\xi=\xi_0+\xi_\perp\) with \(\xi_0\in\ker D_U\) and \(\xi_\perp\perp\ker D_U\).  Then
\begin{equation}
 D_UG_UD_U^*X
 =D_UG_U\Delta_U^{(0)}\xi
 =D_U\xi_\perp
 =D_U\xi=X.
\end{equation}
Thus \(D_UG_UD_U^*\) is the identity on \(\operatorname{Ran}D_U\) and is therefore the orthogonal projection onto that subspace.  Its complement is the orthogonal projection onto \(\ker D_U^*\), which proves \eqref{eq:ch3-vertical-horizontal-projections}.
\end{proof}\begin{proposition}[Gauge covariance of the spectral splitting]
\label{prop:ch3-gauge-covariance-splitting}
For \(h\in\mathscr K_\Gamma\), define unitary maps
\begin{equation}
\label{eq:ch3-cochain-gauge-representations}
 (R_h^0\xi)_v=\operatorname{Ad}_{h_v}\xi_v,
 \qquad
 (R_h^1X)_e=\operatorname{Ad}_{h_{s(e)}}X_e.
\end{equation}
Then
\begin{equation}
\label{eq:ch3-D-covariance}
 D_{h\cdot U}R_h^0=R_h^1D_U,
 \qquad
 D_{h\cdot U}^*R_h^1=R_h^0D_U^*,
\end{equation}
\begin{equation}
\label{eq:ch3-laplacian-green-covariance}
 \Delta_{h\cdot U}^{(0)}R_h^0=R_h^0\Delta_U^{(0)},
 \qquad
 G_{h\cdot U}R_h^0=R_h^0G_U,
\end{equation}
and
\begin{equation}
\label{eq:ch3-projection-covariance}
 P_{h\cdot U}^{\mathrm V}R_h^1=R_h^1P_U^{\mathrm V},
 \qquad
 P_{h\cdot U}^{\mathrm H}R_h^1=R_h^1P_U^{\mathrm H}.
\end{equation}
\end{proposition}\begin{proof}
Using \eqref{eq:ch3-gauge-action}, one computes
\begin{align}
 (D_{h\cdot U}R_h^0\xi)_e
 &=\operatorname{Ad}_{h_{s(e)}}\xi_{s(e)}
 -\operatorname{Ad}_{h_{s(e)}U_eh_{t(e)}^{-1}}
  \operatorname{Ad}_{h_{t(e)}}\xi_{t(e)}\notag\\
 &=\operatorname{Ad}_{h_{s(e)}}
   \left(\xi_{s(e)}-\operatorname{Ad}_{U_e}\xi_{t(e)}\right)
 =(R_h^1D_U\xi)_e.
\end{align}
This proves the first relation in \eqref{eq:ch3-D-covariance}.  Taking adjoints gives the second.  The Laplacian relation follows by composition.  The kernel projection and Green operator are Borel functions of the finite-dimensional self-adjoint operator \(\Delta_U^{(0)}\), so unitary covariance of the Laplacian implies unitary covariance of both.  Substitution into \eqref{eq:ch3-vertical-horizontal-projections} proves \eqref{eq:ch3-projection-covariance}.
\end{proof}\begin{proposition}[Smoothness on constant-rank strata]
\label{prop:ch3-smooth-pseudoinverse}
Let \(S\subset\mathscr A_\Gamma\) be a smooth submanifold on which \(\operatorname{rank}D_U\) is constant.  Then the maps
\begin{equation}
 U\longmapsto \Pi_U^0,
 \qquad
 U\longmapsto G_U,
 \qquad
 U\longmapsto P_U^{\mathrm V},
 \qquad
 U\longmapsto P_U^{\mathrm H}
\end{equation}
are smooth on \(S\).  If \(K\subset S\) is compact, then
\begin{equation}
\label{eq:ch3-uniform-green-on-compact-stratum}
 \sup_{U\in K}\|G_U\|<\infty.
\end{equation}
No corresponding bound over all of \(\mathscr A_\Gamma\) follows without controlling approach to loci where the stabilizer dimension increases, equivalently where the rank drops.
\end{proposition}\begin{proof}
The entries of \(D_U\), and therefore those of \(\Delta_U^{(0)}\), depend smoothly on \(U\).  Fix \(U_0\in S\).  Constant rank implies constant nullity of \(\Delta_U^{(0)}\) on \(S\).  Since the nonzero spectrum of \(\Delta_{U_0}^{(0)}\) is finite, there is \(\delta>0\) such that
\begin{equation}
 \operatorname{spec}(\Delta_{U_0}^{(0)})\subset\{0\}\cup[2\delta,\infty).
\end{equation}
Continuity of eigenvalues and constant nullity imply, after shrinking to a neighborhood of \(U_0\) in \(S\),
\begin{equation}
 \operatorname{spec}(\Delta_U^{(0)})\subset\{0\}\cup[\delta,\infty).
\end{equation}
The kernel projection is then the Riesz projection
\begin{equation}
\label{eq:ch3-riesz-kernel-projection}
 \Pi_U^0=\frac{1}{2\pi i}\int_{|z|=\delta/2}
 (z-\Delta_U^{(0)})^{-1}\,dz.
\end{equation}
The resolvent depends smoothly on \(U\), so \(\Pi_U^0\) is smooth.  The identity
\begin{equation}
\label{eq:ch3-pseudoinverse-formula}
 G_U=(I-\Pi_U^0)(\Delta_U^{(0)}+\Pi_U^0)^{-1}(I-\Pi_U^0)
\end{equation}
shows that \(G_U\) is smooth as well.  Smoothness of the vertical and horizontal projections follows from \eqref{eq:ch3-vertical-horizontal-projections}.  This is the finite-dimensional constant-rank pseudoinverse mechanism studied abstractly in \cite{GolubPereyra1973,Kato1995}. The smallest positive eigenvalue of \(\Delta_U^{(0)}\) is a positive continuous function locally on \(S\).  Its reciprocal is \(\|G_U\|\).  A finite cover of the compact set \(K\) therefore gives \eqref{eq:ch3-uniform-green-on-compact-stratum}.  When a sequence approaches a locus where the stabilizer dimension increases, equivalently where the rank drops, an additional eigenvalue can converge to zero and the Green norm can diverge.  Thus the final statement is a genuine limitation rather than an artifact of the proof.
\end{proof} 
The vertical-horizontal splitting in \Cref{thm:ch3-vertical-horizontal-decomposition} is exact for every background because it is attached directly to a single group action.  A different issue arises when one attempts to extend \(D_U\) to a sequence of covariant derivatives on higher-degree cochains.  In a curved background, consecutive covariant derivatives do not compose to zero.  The following elementary result records the precise linear-algebraic consequence.\begin{theorem}[Curved finite-dimensional Hodge identity]
\label{thm:ch3-curved-hodge}
Let \(E_{-},E,E_{+}\) be finite-dimensional Hilbert spaces, and let
\begin{equation}
 A:E_{-}\longrightarrow E,
 \qquad
 B:E\longrightarrow E_{+}
\end{equation}
be linear maps.  Define
\begin{equation}
\label{eq:ch3-curved-laplacian}
 \Delta=A A^*+B^*B.
\end{equation}
Then
\begin{equation}
\label{eq:ch3-curved-kernel}
 \ker\Delta=\ker A^*\cap\ker B,
\end{equation}
\begin{equation}
\label{eq:ch3-curved-range}
 E=\ker\Delta\oplus\bigl(\operatorname{Ran}A+\operatorname{Ran}B^*\bigr),
\end{equation}
where the second summand need not be direct.  Moreover,
\begin{equation}
\label{eq:ch3-orthogonality-curvature}
 \operatorname{Ran}A\perp\operatorname{Ran}B^*
 \quad\Longleftrightarrow\quad BA=0.
\end{equation}
If \(BA=0\), then
\begin{equation}
\label{eq:ch3-flat-hodge}
 E=\ker\Delta\oplus\operatorname{Ran}A\oplus\operatorname{Ran}B^*
\end{equation}
is an orthogonal direct sum.
\end{theorem}\begin{proof}
For \(x\in E\),
\begin{equation}
\label{eq:ch3-curved-energy}
 \langle x,\Delta x\rangle
 =\|A^*x\|^2+\|Bx\|^2.
\end{equation}
Hence \(\Delta x=0\) if and only if \(A^*x=0\) and \(Bx=0\), proving \eqref{eq:ch3-curved-kernel}.  The orthogonal complement of \(\operatorname{Ran}A+\operatorname{Ran}B^*\) is
\begin{equation}
 (\operatorname{Ran}A)^\perp\cap(\operatorname{Ran}B^*)^\perp
 =\ker A^*\cap\ker B
 =\ker\Delta.
\end{equation}
Finite dimensionality then gives \eqref{eq:ch3-curved-range}. For \(u\in E_{-}\) and \(v\in E_{+}\),
\begin{equation}
 \langle Au,B^*v\rangle_E=\langle BAu,v\rangle_{E_{+}}.
\end{equation}
Thus the two ranges are orthogonal for all \(u,v\) if and only if \(BA=0\), proving \eqref{eq:ch3-orthogonality-curvature}.  Under this condition the sum in \eqref{eq:ch3-curved-range} is orthogonal and therefore direct, giving \eqref{eq:ch3-flat-hodge}.
\end{proof}To identify the obstruction geometrically, let \(\mathcal P\) be a finite set of oriented plaquettes in a lattice graph.  Fix a base vertex \(b(p)\) and an ordered boundary for each plaquette, and define the plaquette-holonomy map
\begin{equation}
\label{eq:ch3-plaquette-map}
 \mathcal F:\mathscr A_\Gamma\longrightarrow G^{\mathcal P},
 \qquad
 \mathcal F_p(U)=U_p.
\end{equation}
Using right trivialization on the target, let
\begin{equation}
\label{eq:ch3-linearized-curvature}
 B_U:C^1_\Gamma(\mathfrak g)\longrightarrow\mathfrak g^{\mathcal P}
\end{equation}
be the differential of \(\mathcal F\) at \(U\).\begin{proposition}[Curvature obstruction to a covariant cochain complex]
\label{prop:ch3-curvature-obstruction}
For \(\xi\in C^0_\Gamma(\mathfrak g)\) and \(p\in\mathcal P\),
\begin{equation}
\label{eq:ch3-BD-curvature}
 (B_UD_U\xi)_p
 =\xi_{b(p)}-\operatorname{Ad}_{U_p}\xi_{b(p)}.
\end{equation}
Consequently, \(B_UD_U=0\) for every vertex field if and only if every plaquette holonomy acts trivially in the adjoint representation.  In particular, flat backgrounds satisfy \(B_UD_U=0\). If \(G\) is nonabelian and some plaquette traverses an edge exactly once, counting both orientations, then \(B_UD_U\ne0\) on an open dense subset of \(\mathscr A_\Gamma\).
\end{proposition}\begin{proof}
The plaquette map is gauge covariant:
\begin{equation}
\label{eq:ch3-plaquette-gauge-covariance}
 \mathcal F_p(h\cdot U)=h_{b(p)}U_ph_{b(p)}^{-1}.
\end{equation}
Let \(h_v(t)=\exp(t\xi_v)\).  The tangent to \(h(t)\cdot U\) at \(t=0\), in right trivialization, is \(D_U\xi\) by \Cref{prop:ch3-DU-action-adjoint}.  Differentiating the right-hand side of \eqref{eq:ch3-plaquette-gauge-covariance} and right-trivializing at \(U_p\) gives
\begin{align}
 \frac{d}{dt}\bigg|_{t=0}
 \left(e^{t\xi_{b(p)}}U_pe^{-t\xi_{b(p)}}\right)U_p^{-1}
 &=\xi_{b(p)}-U_p\xi_{b(p)}U_p^{-1}\notag\\
 &=\xi_{b(p)}-\operatorname{Ad}_{U_p}\xi_{b(p)}.
\end{align}
This is \eqref{eq:ch3-BD-curvature}.  The composition vanishes for every \(\xi\) precisely when \(\operatorname{Ad}_{U_p}=I\) for every plaquette.  For a connected Lie group, the kernel of the adjoint representation is the center, so this condition says that all plaquette holonomies are adjoint-central.  Flatness is the special case \(U_p=1\). In an abelian group all holonomies are central, even when curvature is present. In a connected nonabelian group the center is a proper closed subgroup and has empty interior, since a subgroup with interior is open and closed. The condition that at least one holonomy is noncentral is open. Holding all other edges fixed, the indicated plaquette has holonomy \(L U_e^{\pm1}R\) for fixed \(L,R\in G\). This is a homeomorphism in \(U_e\). In every product neighborhood one can therefore choose \(U_e\) to obtain a noncentral holonomy, which proves density.
\end{proof}\begin{corollary}[Scope of the Hodge decomposition]
\label{cor:ch3-hodge-scope}
For a non-flat lattice connection, the formal expression
\begin{equation}
 \ker\Delta_U^{(1)}\oplus\operatorname{Ran}D_U
 \oplus\operatorname{Ran}B_U^*
\end{equation}
is not, in general, an orthogonal decomposition.  The exact decomposition available without a flatness assumption is the vertical-horizontal splitting \eqref{eq:ch3-C1-splitting}, together with the curved identity \eqref{eq:ch3-curved-range}.
\end{corollary}\begin{proof}
Apply \Cref{thm:ch3-curved-hodge} with \(A=D_U\) and \(B=B_U\).  By \Cref{prop:ch3-curvature-obstruction}, the orthogonality criterion \(B_UD_U=0\) fails whenever a plaquette has noncentral holonomy.  The vertical-horizontal decomposition depends only on \(D_U\) and remains valid by \Cref{thm:ch3-vertical-horizontal-decomposition}.
\end{proof}
Let \(\Delta_{\mathscr A}\geq0\) denote the nonnegative Laplace-Beltrami operator of the product bi-invariant metric on \(\mathscr A_\Gamma\).  For \(s\in\mathbb R\), define
\begin{equation}
\label{eq:ch3-Sobolev-definition}
 H^s(\mathscr A_\Gamma)
 =\operatorname{Dom}\bigl((I+\Delta_{\mathscr A})^{s/2}\bigr)
\end{equation}
for \(s\geq0\), with the usual completion-duality definition for \(s<0\).  The norm is
\begin{equation}
\label{eq:ch3-Sobolev-norm}
 \|f\|_{H^s}
 =\|(I+\Delta_{\mathscr A})^{s/2}f\|_{L^2(d\nu_\Gamma)}.
\end{equation}
The unitary gauge representation on functions is
\begin{equation}
\label{eq:ch3-unitary-gauge-representation}
 (\mathcal U_hf)(U)=f(h^{-1}\cdot U).
\end{equation}\Dtopic{technical.9}{Invariant Dirichlet forms and spectral bounds}
\begin{definition}[Gauge averaging]
\label{def:ch3-gauge-averaging}
The gauge-averaging operator is
\begin{equation}
\label{eq:ch3-gauge-average}
 (\mathcal P_{\mathrm{inv}}f)(U)
 =\int_{\mathscr K_\Gamma}f(h^{-1}\cdot U)\,dh.
\end{equation}
The invariant Sobolev space is
\begin{equation}
\label{eq:ch3-invariant-Sobolev}
 H^s(\mathscr A_\Gamma)^{\mathscr K_\Gamma}
 =\{f\in H^s(\mathscr A_\Gamma):\mathcal U_hf=f
 \text{ for every }h\in\mathscr K_\Gamma\}.
\end{equation}
\end{definition}\begin{proposition}[Invariant Sobolev projection]
\label{prop:ch3-invariant-Sobolev-projection}
The operator \(\mathcal P_{\mathrm{inv}}\) is the orthogonal projection of \(L^2(d\nu_\Gamma)\) onto the gauge-invariant subspace.  It commutes with \(\Delta_{\mathscr A}\), extends to a contraction on \(H^s(\mathscr A_\Gamma)\) for every \(s\in\mathbb R\), and has range \(H^s(\mathscr A_\Gamma)^{\mathscr K_\Gamma}\).
\end{proposition}\begin{proof}
The representation \(\mathcal U\) is unitary because the gauge action preserves \(d\nu_\Gamma\).  Haar invariance gives
\begin{equation}
 \mathcal U_k\mathcal P_{\mathrm{inv}}=
 \mathcal P_{\mathrm{inv}}
 =\mathcal P_{\mathrm{inv}}\mathcal U_k
\end{equation}
for every \(k\in\mathscr K_\Gamma\).  A second Haar integration shows that \(\mathcal P_{\mathrm{inv}}^2=\mathcal P_{\mathrm{inv}}\), and the change of variables \(h\mapsto h^{-1}\) shows self-adjointness.  Thus it is the orthogonal projection onto the invariant vectors. Each gauge transformation is an isometry of \(\mathscr A_\Gamma\), so pullback by that transformation commutes with the Laplace-Beltrami operator.  Hence \(\mathcal U_h\Delta_{\mathscr A}=\Delta_{\mathscr A}\mathcal U_h\) on smooth functions and, by self-adjoint functional calculus, on the operator domain.  Haar integration yields
\begin{equation}
 \mathcal P_{\mathrm{inv}}(I+\Delta_{\mathscr A})^{s/2}
 =(I+\Delta_{\mathscr A})^{s/2}\mathcal P_{\mathrm{inv}}.
\end{equation}
Since \(\mathcal P_{\mathrm{inv}}\) is an \(L^2\)-contraction, this identity gives the contraction property in \(H^s\) for \(s\geq0\); duality gives the negative-order case.  The range statement follows from the projection property.
\end{proof}\begin{theorem}[Density of smooth gauge-invariant functions]
\label{thm:ch3-smooth-invariant-density}
For every \(s\in\mathbb R\),
\begin{equation}
\label{eq:ch3-smooth-invariant-density}
 C^\infty(\mathscr A_\Gamma)^{\mathscr K_\Gamma}
 \text{ is dense in }
 H^s(\mathscr A_\Gamma)^{\mathscr K_\Gamma}.
\end{equation}
The quotient smooth structure may therefore be defined by
\begin{equation}
\label{eq:ch3-quotient-smooth-functions}
 C^\infty(\mathscr A_\Gamma/\mathscr K_\Gamma)
 =C^\infty(\mathscr A_\Gamma)^{\mathscr K_\Gamma}.
\end{equation}
This definition is compatible with the local slice models of \Cref{thm:ch3-orbit-type-stratification}.
\end{theorem}\begin{proof}
Let \(f\in H^s(\mathscr A_\Gamma)^{\mathscr K_\Gamma}\).  For \(t>0\), set
\begin{equation}
 f_t=e^{-t\Delta_{\mathscr A}}f.
\end{equation}
The heat operator is smoothing on the compact manifold, so \(f_t\in C^\infty(\mathscr A_\Gamma)\).  Since the heat semigroup commutes with the gauge representation, \(f_t\) is gauge invariant.  In the spectral resolution of \(\Delta_{\mathscr A}\), the multiplier \(e^{-t\lambda}\) converges pointwise to \(1\) and is bounded by \(1\).  Dominated convergence in the weighted spectral measure defining the \(H^s\)-norm gives \(\|f_t-f\|_{H^s}\to0\) as \(t\downarrow0\).  This proves \eqref{eq:ch3-smooth-invariant-density}.  The compatibility assertion is the standard quotient-smooth structure for proper compact-group actions; the slice theorem and invariant smooth-function theory are developed in \cite{Palais1961,Schwarz1975,Bredon1972}.
\end{proof}\begin{proposition}[Horizontal character of invariant gradients]
\label{prop:ch3-invariant-gradient-horizontal}
Let \(f\in C^1(\mathscr A_\Gamma)\).  If \(f\) is gauge invariant, then
\begin{equation}
\label{eq:ch3-gradient-horizontal}
 \nabla f(U)\in\mathcal H_U=\ker D_U^*
\end{equation}
for every \(U\).  Conversely, because \(G\) and hence \(\mathscr K_\Gamma\) are connected, if \(df_U\) annihilates \(\mathcal V_U\) for every \(U\), then \(f\) is gauge invariant.
\end{proposition}\begin{proof}
Let \(\xi\in C^0_\Gamma(\mathfrak g)\) and set \(h(t)=\exp(t\xi)\).  If \(f\) is invariant, then
\begin{equation}
 0=\frac{d}{dt}\bigg|_{t=0}f(h(t)\cdot U)
 =df_U(D_U\xi)
 =\langle\nabla f(U),D_U\xi\rangle.
\end{equation}
Thus \(\nabla f(U)\perp\operatorname{Ran}D_U\), which is \eqref{eq:ch3-gradient-horizontal}. Conversely, if \(df\) annihilates every vertical vector, then the derivative of \(t\mapsto f(h(t)\cdot U)\) vanishes along every one-parameter subgroup of \(\mathscr K_\Gamma\).  Hence \(f\) is constant on the identity component of every gauge orbit.  Since \(G\) is connected, \(\mathscr K_\Gamma=G^V\) is connected, so each orbit is connected and \(f\) is constant on every orbit.
\end{proof}
Let \(w\in C^\infty(\mathscr A_\Gamma)\) be strictly positive and gauge invariant, normalized by
\begin{equation}
\label{eq:ch3-weight-normalization}
 \int_{\mathscr A_\Gamma}w\,d\nu_\Gamma=1.
\end{equation}
Set
\begin{equation}
\label{eq:ch3-weighted-measure}
 d\pi=w\,d\nu_\Gamma.
\end{equation}
Compactness implies the existence of constants \(0<w_-\leq w_+<\infty\) with
\begin{equation}
\label{eq:ch3-weight-bounds}
 w_-\leq w(U)\leq w_+
\end{equation}
for every \(U\).\begin{definition}[Weighted gradient form and Laplacian]
\label{def:ch3-weighted-form}
On \(C^\infty(\mathscr A_\Gamma)\), define
\begin{equation}
\label{eq:ch3-weighted-form}
 \mathcal Q_w(f,g)
 =\int_{\mathscr A_\Gamma}
 \langle\nabla f,\nabla g\rangle\,d\pi.
\end{equation}
The formal weighted Laplacian is
\begin{equation}
\label{eq:ch3-weighted-laplacian}
 L_wf=-w^{-1}\operatorname{div}(w\nabla f).
\end{equation}
\end{definition}\begin{theorem}[Weighted self-adjoint realization]
\label{thm:ch3-weighted-laplacian}
The form \(\mathcal Q_w\) is closable in \(L^2(d\pi)\), and its closure has domain \(H^1(\mathscr A_\Gamma)\).  The associated nonnegative self-adjoint operator is the Friedrichs realization of \(L_w\).  It has compact resolvent, its kernel is the one-dimensional space of constant functions, and it commutes with gauge averaging.  The restriction to the invariant Hilbert space
\begin{equation}
\label{eq:ch3-physical-weighted-Hilbert}
 \mathcal H_{\mathrm{inv}}=L^2(d\pi)^{\mathscr K_\Gamma}
\end{equation}
has compact resolvent and the same zero eigenspace.
\end{theorem}\begin{proof}
The bounds \eqref{eq:ch3-weight-bounds} imply equivalence of the weighted and unweighted \(L^2\)-norms and of the corresponding first-order Sobolev norms.  Consequently, the norm
\begin{equation}
 \|f\|_{L^2(d\pi)}^2+\mathcal Q_w(f,f)
\end{equation}
is equivalent on smooth functions to the standard \(H^1\)-norm.  Since \(H^1(\mathscr A_\Gamma)\) is complete, \(\mathcal Q_w\) is closable and its closure has domain \(H^1\). On the compact manifold without boundary, integration by parts gives, for smooth \(f,g\),
\begin{equation}
\label{eq:ch3-weighted-integration-by-parts}
 \mathcal Q_w(f,g)
 =\int f\left[-w^{-1}\operatorname{div}(w\nabla g)\right]d\pi.
\end{equation}
The representation theorem for closed semibounded forms therefore identifies the associated operator with the Friedrichs realization of \eqref{eq:ch3-weighted-laplacian}; see \cite{FukushimaOshimaTakeda2011,ReedSimonI1980}. The embedding \(H^1(\mathscr A_\Gamma)\hookrightarrow L^2(d\pi)\) is compact by the Rellich theorem and norm equivalence.  The resolvent of the form operator maps bounded subsets of \(L^2\) into bounded subsets of the form domain, so composition with the compact embedding shows that the resolvent is compact. If \(f\) lies in the kernel, then \(\mathcal Q_w(f,f)=0\), hence \(\nabla f=0\) weakly.  Since \(\mathscr A_\Gamma\) is connected, \(f\) is constant.  Conversely, constants are plainly in the kernel. The metric and the weight are gauge invariant, so \(\mathcal Q_w(\mathcal U_hf,\mathcal U_hg)=\mathcal Q_w(f,g)\).  Gauge averaging therefore commutes with the closed form and with its associated operator and resolvent.  The invariant subspace is reducing.  The restriction of a compact resolvent to a reducing closed subspace is compact, and the only invariant zero modes are again the constants.
\end{proof}The positive finite-volume vacuum density obtained by a ground-state transform of a smooth transfer kernel fits the preceding framework.\begin{lemma}[Smoothness of eigenfunctions of smooth integral kernels]
\label{lem:ch3-smooth-kernel-eigenfunction}
Let \(M\) be a compact smooth manifold with a smooth positive measure \(d\mu\), and let \(K\in C^\infty(M\times M)\).  Define
\begin{equation}
 (Tf)(x)=\int_M K(x,y)f(y)\,d\mu(y).
\end{equation}
Then \(T:L^2(d\mu)\to C^\infty(M)\).  If \(Tf=\lambda f\) with \(\lambda\neq0\), then \(f\in C^\infty(M)\).
\end{lemma}\begin{proof}
For every differential operator \(D_x\) in the \(x\)-variable,
\begin{equation}
 D_xTf(x)=\int_M D_xK(x,y)f(y)\,d\mu(y).
\end{equation}
The right-hand side is well defined and continuous by Cauchy-Schwarz, since \(D_xK\) is smooth on the compact product and therefore has uniformly bounded \(L^2\)-norm in the \(y\)-variable.  Repeating the argument for derivatives of arbitrary order shows that \(Tf\) is smooth.  If \(Tf=\lambda f\) with \(\lambda\neq0\), then \(f=\lambda^{-1}Tf\) is smooth.
\end{proof}\begin{definition}[Invariant Poincar\'e constant]
\label{def:ch3-invariant-poincare}
Assume that \(\mathcal H_{\mathrm{inv}}\) contains nonconstant functions.  Define
\begin{equation}
\label{eq:ch3-invariant-first-eigenvalue}
 \lambda_1^{\mathrm{inv}}(w)
 =\inf\left\{
 \mathcal Q_w(f,f):
 f\in H^1(\mathscr A_\Gamma)^{\mathscr K_\Gamma},
 \int f\,d\pi=0,
 \|f\|_{L^2(d\pi)}=1
 \right\}.
\end{equation}
\end{definition}\begin{proposition}[Finite-volume invariant Poincar\'e inequality]
\label{prop:ch3-invariant-poincare}
One has \(\lambda_1^{\mathrm{inv}}(w)>0\), and every invariant \(f\in H^1\) satisfies
\begin{equation}
\label{eq:ch3-invariant-poincare-inequality}
 \mathcal Q_w(f,f)
 \geq\lambda_1^{\mathrm{inv}}(w)
 \int\left|f-\int f\,d\pi\right|^2d\pi.
\end{equation}
If the graph has at least one cycle and \(G\) is nontrivial, then nonconstant invariant smooth functions exist.
\end{proposition}\begin{proof}
The inequality follows directly from the variational definition once positivity of the infimum is known.  Suppose, to the contrary, that the infimum is zero.  Then there is a sequence of invariant functions \(f_n\in H^1\) with zero mean, unit \(L^2\)-norm, and \(\mathcal Q_w(f_n,f_n)\to0\).  The sequence is bounded in \(H^1\), so compactness of the embedding into \(L^2\) gives a subsequence converging strongly in \(L^2\) to a function \(f\).  Weak lower semicontinuity gives \(\mathcal Q_w(f,f)=0\), hence \(f\) is constant by \Cref{thm:ch3-weighted-laplacian}.  The zero-mean condition forces \(f=0\), contradicting strong convergence and \(\|f_n\|_2=1\).  Thus \(\lambda_1^{\mathrm{inv}}(w)>0\). If \(r\geq1\), choose a chord and a nonconstant continuous class function \(\varphi\) on \(G\), for example the real part of the character of a nontrivial finite-dimensional representation.  Then \(U\mapsto\varphi(q_e(U))\) is a nonconstant smooth gauge-invariant function by \eqref{eq:ch3-q-covariance}.
\end{proof} 
The orbit space is singular, but the isoperimetric route to a Poincar\'e estimate can be formulated entirely on the smooth manifold \(\mathscr A_\Gamma\) by restricting to invariant sets.  Let \(\Omega\subset\mathscr A_\Gamma\) be an open set with smooth boundary.  Its weighted perimeter is
\begin{equation}
\label{eq:ch3-weighted-perimeter}
 \operatorname{Per}_w(\Omega)
 =\frac{1}{\operatorname{Vol}(\mathscr A_\Gamma)}\int_{\partial\Omega}w\,d\sigma,
\end{equation}
where \(d\sigma\) is the ordinary Riemannian hypersurface measure.  The denominator is the total Riemannian volume, so the surface measure has the same normalization as \(d\nu_\Gamma\).  We write \(\operatorname{Per}\) for this perimeter at \(w=1\).\begin{definition}[Invariant Cheeger constant]
\label{def:ch3-invariant-cheeger}
The gauge-invariant weighted Cheeger constant is
\begin{equation}
\label{eq:ch3-invariant-cheeger}
 h_{\mathrm{inv}}(w)
 =\inf_{\Omega}
 \frac{\operatorname{Per}_w(\Omega)}
 {\min\{\pi(\Omega),1-\pi(\Omega)\}},
\end{equation}
where the infimum is over gauge-invariant open sets with smooth boundary and \(0<\pi(\Omega)<1\).
\end{definition}\begin{theorem}[Gauge-invariant Cheeger inequality]
\label{thm:ch3-invariant-cheeger}
Suppose first that \(\mathcal H_{\mathrm{inv}}\) contains nonconstant functions as in \cref{def:ch3-invariant-poincare}.  The invariant Poincar\'e constant satisfies
\begin{equation}
\label{eq:ch3-cheeger-inequality}
 \lambda_1^{\mathrm{inv}}(w)
 \geq\frac{h_{\mathrm{inv}}(w)^2}{4}.
\end{equation}
Moreover, \(0<h_{\mathrm{inv}}(w)<\infty\) at each such fixed finite graph and smooth strictly positive invariant probability weight.  In the remaining case both variational families are empty, with both infima equal to \(+\infty\) in the extended convention.
\end{theorem}\begin{proof}
On a tree the gauge action is transitive.  For trivial \(G\) the configuration space is a point.  These cases have neither a nonconstant invariant \(L^2\) vector nor an admissible invariant cut.  This includes every connected zero-dimensional \(G\), since its points are open by the chart property.  Otherwise there is a cycle and a nonconstant real smooth invariant function by \cref{prop:ch3-invariant-poincare}, taking a real or imaginary part if necessary.  A regular value strictly between two attained values gives an invariant smooth cut of finite perimeter with both sides of positive measure.  Indeed the two strict inequalities give nonempty open sets, and the level hypersurface is compact.  The variational families are therefore nonempty.
Let \(f\in C^\infty(\mathscr A_\Gamma)^{\mathscr K_\Gamma}\) be real-valued, and let \(m\) be a median of \(f\) with respect to \(\pi\), so that
\begin{equation}
 \pi(\{f\geq m\})\geq\frac12,
 \qquad
 \pi(\{f\leq m\})\geq\frac12.
\end{equation}
Set \(u=(f-m)_+\) and \(v=(m-f)_+\).  Both are gauge invariant, and every positive superlevel set of either has measure at most \(1/2\).  Apply Sard's theorem to the smooth functions \(f-m\) and \(m-f\).  For \(r>0\) the set \(\{u^2>r^2\}\) equals \(\{f-m>r\}\).  Squaring the exceptional positive values preserves nullity by local Lipschitz continuity.  The same reasoning applies to \(v\).  Weighted coarea for \(f-m\) on the positive levels, with weight \(2r\), and the substitution \(t=r^2\) give
\begin{equation}
\label{eq:ch3-coarea-u2}
 \int |\nabla(u^2)|\,d\pi
 =\int_0^\infty
 \operatorname{Per}_w(\{u^2>t\})\,dt.
\end{equation}
The superlevel sets are invariant, so the definition of \(h_{\mathrm{inv}}(w)\) and the layer-cake identity yield
\begin{equation}
\label{eq:ch3-cheeger-coarea-lower}
 \int |\nabla(u^2)|\,d\pi
 \geq h_{\mathrm{inv}}(w)
 \int_0^\infty\pi(\{u^2>t\})\,dt
 =h_{\mathrm{inv}}(w)\int u^2\,d\pi.
\end{equation}
The coarea and layer-cake formulas used here are standard in geometric measure theory; see \cite{EvansGariepy2015}.  Since \(|\nabla(u^2)|=2u|\nabla u|\) almost everywhere, Cauchy-Schwarz gives
\begin{equation}
 h_{\mathrm{inv}}(w)\|u\|_2^2
 \leq2\|u\|_2\|\nabla u\|_2.
\end{equation}
If \(u\neq0\), division and squaring yield
\begin{equation}
\label{eq:ch3-cheeger-positive-part}
 \int|\nabla u|^2d\pi
 \geq\frac{h_{\mathrm{inv}}(w)^2}{4}\int u^2d\pi.
\end{equation}
The same estimate holds for \(v\).  Their positivity sets are disjoint.  The weak gradients of the positive parts are \(\mathbf 1_{\{f>m\}}\nabla f\) and \(-\mathbf 1_{\{f<m\}}\nabla f\), respectively, by the Sobolev truncation rule.  Consequently,
\begin{equation}
 \int|\nabla f|^2d\pi
 \geq\int|\nabla u|^2d\pi+\int|\nabla v|^2d\pi
 \geq\frac{h_{\mathrm{inv}}(w)^2}{4}
 \int|f-m|^2d\pi.
\end{equation}
The mean minimizes the squared distance to constants, so
\begin{equation}
 \int\left|f-\int f\,d\pi\right|^2d\pi
 \leq\int|f-m|^2d\pi.
\end{equation}
Adding the variance and energy estimates for the real and imaginary parts proves the inequality for complex smooth invariant functions.  Density from \Cref{thm:ch3-smooth-invariant-density} extends it to the invariant form domain.  This is the weighted invariant version of Cheeger's argument \cite{Cheeger1970,Chavel1984}. To prove positivity, let \(h_g\) be the ordinary unweighted Cheeger constant of the compact connected Riemannian manifold \(\mathscr A_\Gamma\).  The compact-manifold isoperimetric inequality gives \(h_g>0\).  By \eqref{eq:ch3-weight-bounds},
\begin{equation}
 \operatorname{Per}_w(\Omega)\geq w_-\operatorname{Per}(\Omega),
 \qquad
 \min\{\pi(\Omega),1-\pi(\Omega)\}
 \leq w_+\min\{\nu_\Gamma(\Omega),1-\nu_\Gamma(\Omega)\}.
\end{equation}
Hence the weighted Cheeger ratio is at least \((w_-/w_+)h_g\).  Restricting the infimum to invariant sets can only increase it, so
\begin{equation}
 h_{\mathrm{inv}}(w)\geq\frac{w_-}{w_+}h_g>0.
\end{equation}
\end{proof}The finite-volume positivity in \Cref{prop:ch3-invariant-poincare,thm:ch3-invariant-cheeger} does not imply a useful thermodynamic or continuum lower bound.  The dimension of \(\mathscr A_\Gamma\), the geometry of its quotient, and the oscillation of the physical density all grow with the lattice.  A mass-gap proof therefore requires estimates whose constants remain controlled as the graph and cutoff vary. Let \(\pi\) be a smooth invariant probability measure as above, and let \(P\) be a self-adjoint operator on \(L^2(d\pi)\) satisfying
\begin{equation}
\label{eq:ch3-markov-operator-assumptions}
 0\leq P\leq I,
 \qquad
 P1=1,
 \qquad
 P\mathcal P_{\mathrm{inv}}=\mathcal P_{\mathrm{inv}}P.
\end{equation}
For a physical time step \(a>0\), define the exact transfer form
\begin{equation}
\label{eq:ch3-transfer-form}
 \mathfrak t_{a,P}(f,g)
 =\frac1a\langle f,(I-P)g\rangle_{L^2(d\pi)}.
\end{equation}
This is the form arising from the ground-state transform of a positive transfer operator.  It need not be a local differential form.\begin{lemma}[Jump-kernel representation]
\label{lem:ch3-jump-kernel}
Suppose that \(P\) has a measurable symmetric Markov kernel \(k\), so that
\begin{equation}
\label{eq:ch3-P-kernel}
 (Pf)(U)=\int k(U,V)f(V)\,d\pi(V),
 \qquad
 k(U,V)=k(V,U),
 \qquad
 \int k(U,V)d\pi(V)=1.
\end{equation}
Then
\begin{equation}
\label{eq:ch3-jump-form}
 \mathfrak t_{a,P}(f,f)
 =\frac{1}{2a}\iint
 |f(U)-f(V)|^2k(U,V)\,d\pi(U)d\pi(V).
\end{equation}
\end{lemma}\begin{proof}
Expanding the square in the right-hand side of \eqref{eq:ch3-jump-form} and using symmetry and the Markov normalization gives
\begin{align}
 \frac12\iint|f(U)-f(V)|^2k(U,V)d\pi(U)d\pi(V)
 &=\int|f(U)|^2d\pi(U)\notag\\
 &\quad-\iint\overline{f(U)}f(V)k(U,V)d\pi(U)d\pi(V)\notag\\
 &=\langle f,(I-P)f\rangle.
\end{align}
Division by \(a\) proves the result.
\end{proof}The next two results make precise how a local spectral-geometric estimate can control the exact nonlocal transfer form.  They are comparison principles, not assertions that the required comparison automatically holds for a Yang-Mills transfer kernel.\begin{theorem}[Coercivity transfer under a form comparison]
\label{thm:ch3-form-comparison-principle}
Fix a subspace of the invariant mean-zero form domain in \(H^1(\mathscr A_\Gamma)\). Assume that for every \(f\) in this subspace
\begin{equation}
\label{eq:ch3-form-comparison-assumption}
 \mathfrak t_{a,P}(f,f)
 \geq c\,\mathcal Q_w(f,f)-\varepsilon\|f\|_{L^2(d\pi)}^2
\end{equation}
for constants \(c>0\) and \(\varepsilon\geq0\).  Then
\begin{equation}
\label{eq:ch3-transfer-gap-from-comparison}
 \mathfrak t_{a,P}(f,f)
 \geq\bigl(c\lambda_1^{\mathrm{inv}}(w)-\varepsilon\bigr)
 \|f\|_{L^2(d\pi)}^2.
\end{equation}
In particular, if \(c\lambda_1^{\mathrm{inv}}(w)>\varepsilon\), the exact transfer form has a positive physical Poincar\'e constant on the specified subspace.
\end{theorem}\begin{proof}
Apply the invariant Poincar\'e inequality \eqref{eq:ch3-invariant-poincare-inequality} to the right-hand side of \eqref{eq:ch3-form-comparison-assumption}.  Since \(f\) has zero mean,
\begin{equation}
 \mathcal Q_w(f,f)
 \geq\lambda_1^{\mathrm{inv}}(w)\|f\|_2^2.
\end{equation}
Substitution gives \eqref{eq:ch3-transfer-gap-from-comparison} there. Boundedness of $I-P$ extends this lower bound to the $L^2$-closure of the chosen subspace. An unbounded Laplacian on an infinite-dimensional sector cannot satisfy the assumed comparison on the entire sector, since the left-hand side on a unit vector is at most $a^{-1}$. A finite spectral band is one possible comparison domain.
\end{proof}\begin{theorem}[Heat-semigroup comparison]
\label{thm:ch3-heat-semigroup-comparison}
Let \(L_w^{\mathrm{inv}}\) be the restriction of the weighted Laplacian to \(\mathcal H_{\mathrm{inv}}\), and let \(\lambda_1^{\mathrm{inv}}(w)\) be its first positive eigenvalue.  Suppose there exist \(\kappa>0\) and \(\tau>0\) such that, in quadratic-form order on the invariant subspace,
\begin{equation}
\label{eq:ch3-heat-comparison-assumption}
 I-P\geq\kappa\bigl(I-e^{-\tau L_w^{\mathrm{inv}}}\bigr).
\end{equation}
Then every invariant mean-zero \(f\in L^2(d\pi)\) satisfies
\begin{equation}
\label{eq:ch3-heat-comparison-gap}
 \mathfrak t_{a,P}(f,f)
 \geq\frac{\kappa}{a}
 \left(1-e^{-\tau\lambda_1^{\mathrm{inv}}(w)}\right)
 \|f\|_{L^2(d\pi)}^2.
\end{equation}
\end{theorem}\begin{proof}
The spectral theorem for \(L_w^{\mathrm{inv}}\) gives
\begin{equation}
 \left\langle f,
 \bigl(I-e^{-\tau L_w^{\mathrm{inv}}}\bigr)f
 \right\rangle
 =\int_{[\lambda_1^{\mathrm{inv}}(w),\infty)}
 \left(1-e^{-\tau\lambda}\right)d\mu_f(\lambda),
\end{equation}
where the spectral measure of a mean-zero invariant function has no mass at \(0\).  Since \(\lambda\mapsto1-e^{-\tau\lambda}\) is increasing,
\begin{equation}
 \left\langle f,
 \bigl(I-e^{-\tau L_w^{\mathrm{inv}}}\bigr)f
 \right\rangle
 \geq
 \left(1-e^{-\tau\lambda_1^{\mathrm{inv}}(w)}\right)\|f\|_2^2.
\end{equation}
Combining this with \eqref{eq:ch3-heat-comparison-assumption} and dividing by \(a\) proves \eqref{eq:ch3-heat-comparison-gap}.
\end{proof}\begin{corollary}[A physical-unit comparison criterion]
\label{cor:ch3-physical-comparison}
Suppose that along a family of finite-cutoff theories indexed by \(a\), one can choose \(\kappa_a\), \(\tau_a\), and \(\lambda_a=\lambda_1^{\mathrm{inv}}(w_a)\) such that \eqref{eq:ch3-heat-comparison-assumption} holds and
\begin{equation}
\label{eq:ch3-physical-comparison-liminf}
 \liminf_{a\downarrow0}
 \frac{\kappa_a}{a}\left(1-e^{-\tau_a\lambda_a}\right)>0.
\end{equation}
Then the associated time-normalized transfer forms have a cutoff-uniform positive Poincar\'e constant on the physical mean-zero subspaces.
\end{corollary}\begin{proof}
The conclusion follows immediately from \eqref{eq:ch3-heat-comparison-gap} and the positive lower limit in \eqref{eq:ch3-physical-comparison-liminf}.
\end{proof}The comparison theorems isolate the exact point at which later Yang-Mills analysis must supply new information.  The finite-dimensional geometry established in this section provides intrinsic horizontal projections, weighted spectral gaps, and isoperimetric estimates without a global gauge selector.  To obtain a continuum mass scale, however, one must prove a comparison such as \eqref{eq:ch3-form-comparison-assumption} or \eqref{eq:ch3-heat-comparison-assumption} with constants whose physical combination remains bounded below uniformly in spatial volume, lattice spacing, and renormalization depth.  That requirement is dynamical and cannot be inferred from compactness of the finite configuration manifold.

\section{Covariant heat kernels and positive multiscale decompositions}
\label{ch:heat-expanded}
\bookmark[level=1,dest=appendix.E]{Appendix E. Covariant heat kernels and positive multiscale decompositions}
This section develops the locality and positivity mechanisms required for a multiscale analysis of finite-cutoff gauge fields.  The principal objects are connection Laplacians on finite metric graphs and their spectral multipliers.  The analysis is carried out at the level of a finite-dimensional Hermitian bundle over the graph, so that it applies simultaneously to adjoint-valued vertex fields, lattice differential forms, and any other finite-rank unitary representation used in a gauge-covariant fluctuation operator.  The dependence on the gauge background enters only through unitary parallel transports.  This simple observation has two consequences that will be used repeatedly.  First, the quadratic form of a connection Laplacian is nonnegative and its heat semigroup is dominated pointwise by the scalar heat semigroup.  Second, every estimate proved from finite hopping range and the unitarity of the transports is uniform in the background connection.

A distinction that is indispensable for later applications is maintained throughout.  Positivity in the Hilbert-space operator order, positivity preservation with respect to a pointwise cone, and Osterwalder-Schrader reflection positivity are different notions.  The heat-semigroup mixtures constructed below are positive in the operator order.  They are gauge covariant and reflection covariant whenever the underlying Laplacian is.  These properties do not, by themselves, imply reflection positivity of an interacting Euclidean measure; that additional property must be proved from an exact boundary factorization at the level of the measure or transfer kernel.

The section has four principal aims.  It first proves a sharp Davies perturbation estimate for covariant graph heat kernels and a Combes-Thomas estimate for arbitrary bounded finite-range operators.  It then separates the two functional calculi relevant to the construction: completely monotone multipliers provide positive Laplace representations, whereas resolvent and polynomial methods provide locality for a much larger class of symbols.  The third aim is an exact positive decomposition of a massive covariance into heat-time shells, together with scale-explicit smoothing and off-diagonal estimates.  Finally, the heat shells are approximated from below by positive polynomial functions of the Laplacian.  This yields positive operators of exact finite propagation and a positive norm-small remainder.  The result is weaker than an exact finite-range decomposition with scale-optimal constants, but it is unconditional for every finite connection Laplacian and it isolates precisely what an exact finite-range theorem must add.  The classical finite-range decompositions of Brydges, Guadagni, and Mitter and of Bauerschmidt provide stronger results for specified scalar Dirichlet forms; their extension to the full gauge-covariant operator family used in a non-Abelian renormalization group is a separate theorem and is not assumed here \cite{BGM2004,Bauerschmidt2013}.

Let \(X\) be a finite set equipped with a metric \(d\).  For each \(x\in X\), let \(\mathscr V_x\) be a complex Hermitian vector space of a fixed finite dimension \(r\).  The associated Hilbert space is
\begin{equation}
\label{eq:ch4-bundle-Hilbert}
 \mathscr H_X=\bigoplus_{x\in X}\mathscr V_x,
 \qquad
 \langle u,v\rangle_{\mathscr H_X}
 =\sum_{x\in X}\langle u(x),v(x)\rangle_{\mathscr V_x}.
\end{equation}
For a subset \(E\subset X\), the orthogonal projection onto the fibers over \(E\) is denoted by \(\mathbf 1_E\).  Every operator \(H\in\mathcal B(\mathscr H_X)\) has a block kernel \(H(x,y)\in\mathcal B(\mathscr V_y,\mathscr V_x)\) determined by
\begin{equation}
\label{eq:ch4-block-kernel}
 (Hu)(x)=\sum_{y\in X}H(x,y)u(y).
\end{equation}

\Dtopic{technical.10}{Covariant graph Laplacians and heat kernels}
\begin{definition}[Propagation and Schur bound]
\label{def:ch4-propagation-Schur}
The propagation of \(H\) is
\begin{equation}
\label{eq:ch4-propagation}
 \operatorname{prop}(H)
 =\inf\{R\ge0:H(x,y)=0\text{ whenever }d(x,y)>R\}.
\end{equation}
Its block Schur bound is
\begin{equation}
\label{eq:ch4-Schur-bound}
 \mathcal J(H)=
 \max\left\{
  \sup_{x\in X}\sum_{y\in X}\|H(x,y)\|,
  \sup_{y\in X}\sum_{x\in X}\|H(x,y)\|
 \right\}.
\end{equation}
Here and below, norms of fiber maps are operator norms.
\end{definition}

\begin{lemma}[Block Schur test]
\label{lem:ch4-block-Schur}
For every \(H\in\mathcal B(\mathscr H_X)\),
\begin{equation}
\label{eq:ch4-block-Schur-estimate}
 \|H\|_{\mathcal B(\mathscr H_X)}\le \mathcal J(H).
\end{equation}
More generally, if
\begin{equation}
\label{eq:ch4-Schur-row-column}
 A=\sup_x\sum_y\|H(x,y)\|,
 \qquad
 B=\sup_y\sum_x\|H(x,y)\|,
\end{equation}
then \(\|H\|\le\sqrt{AB}\).
\end{lemma}

\begin{proof}
Put \(a_{xy}=\|H(x,y)\|\).  For \(u\in\mathscr H_X\), the Cauchy-Schwarz inequality with weights \(a_{xy}\) gives
\begin{equation}
\label{eq:ch4-Schur-pointwise-proof}
 \|(Hu)(x)\|^2
 \le
 \left(\sum_y a_{xy}\right)
 \left(\sum_y a_{xy}\|u(y)\|^2\right).
\end{equation}
Summing over \(x\) and using \(\sum_y a_{xy}\le A\) yields
\begin{align}
\label{eq:ch4-Schur-sum-proof}
 \|Hu\|^2
 &\le A\sum_{x,y}a_{xy}\|u(y)\|^2
 =A\sum_y\left(\sum_xa_{xy}\right)\|u(y)\|^2 \\
 &\le AB\|u\|^2.
\end{align}
Taking square roots proves the general assertion, and \eqref{eq:ch4-block-Schur-estimate} follows because \(A,B\le\mathcal J(H)\).
\end{proof}

The principal example is a unitary connection Laplacian.  Let \(\Gamma=(X,\mathcal E)\) be a finite connected undirected graph with at least two vertices, and let \(d\) be its graph distance.  For adjacent vertices \(x\sim y\), let \(c_{xy}=c_{yx}>0\) be a symmetric conductance, and put
\begin{equation}
\label{eq:ch4-weighted-degree}
 d_c(x)=\sum_{y:y\sim x}c_{xy},
 \qquad
 \kappa=\max_{x\in X}d_c(x).
\end{equation}
A unitary connection is a family of unitary maps
\begin{equation}
\label{eq:ch4-unitary-connection}
 U_{xy}:\mathscr V_y\longrightarrow\mathscr V_x,
 \qquad
 U_{yx}=U_{xy}^{*},
\end{equation}
indexed by the oriented adjacent pairs.

\begin{definition}[Connection Laplacian]
\label{def:ch4-connection-Laplacian}
The connection Laplacian associated with \(U\) is the operator \(\Delta_U\) on \(\mathscr H_X\) defined by
\begin{equation}
\label{eq:ch4-connection-Laplacian}
 (\Delta_Uu)(x)
 =\sum_{y:y\sim x}c_{xy}\bigl(u(x)-U_{xy}u(y)\bigr).
\end{equation}
The scalar graph Laplacian with the same conductances is
\begin{equation}
\label{eq:ch4-scalar-Laplacian}
 (\Delta_0f)(x)
 =\sum_{y:y\sim x}c_{xy}\bigl(f(x)-f(y)\bigr),
 \qquad f:X\to\mathbb C.
\end{equation}
\end{definition}

\begin{proposition}[Self-adjointness, positivity, and spectral bound]
\label{prop:ch4-Laplacian-basic}
The operator \(\Delta_U\) is self-adjoint, nonnegative, and has propagation at most one.  Its quadratic form is
\begin{equation}
\label{eq:ch4-Laplacian-form}
 \langle u,\Delta_Uu\rangle
 =\frac12\sum_{x,y\in X}c_{xy}
 \|u(x)-U_{xy}u(y)\|^2,
\end{equation}
where \(c_{xy}=0\) for nonadjacent vertices.  In particular,
\begin{equation}
\label{eq:ch4-Laplacian-norm-bound}
 0\le\Delta_U\le 2\kappa\mathbf 1,
 \qquad
 \operatorname{spec}(\Delta_U)\subset[0,2\kappa].
\end{equation}
\end{proposition}

\begin{proof}
Using \(c_{xy}=c_{yx}\) and \(U_{yx}=U_{xy}^{*}\), one obtains
\begin{align}
\label{eq:ch4-form-expansion}
 \frac12\sum_{x,y}c_{xy}\|u(x)-U_{xy}u(y)\|^2
 &=\sum_xd_c(x)\|u(x)\|^2
   -\sum_{x,y}c_{xy}\operatorname{Re}
     \langle u(x),U_{xy}u(y)\rangle \\
 &=\langle u,\Delta_Uu\rangle.
\end{align}
The right-hand side is real and nonnegative, which proves self-adjointness and nonnegativity because the space is finite dimensional.  The formula \eqref{eq:ch4-connection-Laplacian} shows that the propagation is at most one.  Finally, the elementary inequality \(\|a-b\|^2\le2\|a\|^2+2\|b\|^2\) gives
\begin{align}
\label{eq:ch4-Laplacian-upper-form}
 \langle u,\Delta_Uu\rangle
 &\le \sum_{x,y}c_{xy}\bigl(\|u(x)\|^2+\|u(y)\|^2\bigr) \\
 &=2\sum_xd_c(x)\|u(x)\|^2
 \le2\kappa\|u\|^2.
\end{align}
The spectral inclusion follows from the spectral theorem.
\end{proof}

\begin{definition}[Gauge transformation]
\label{def:ch4-gauge-transformation}
A gauge transformation is a family \(g=(g_x)_{x\in X}\) of unitary maps \(g_x\in\mathcal U(\mathscr V_x)\).  It acts on sections and connections by
\begin{equation}
\label{eq:ch4-gauge-transform}
 (\mathcal U_gu)(x)=g_xu(x),
 \qquad
 U^g_{xy}=g_xU_{xy}g_y^{*}.
\end{equation}
\end{definition}

\begin{proposition}[Gauge covariance]
\label{prop:ch4-gauge-covariance}
For every gauge transformation \(g\),
\begin{equation}
\label{eq:ch4-Laplacian-gauge-covariance}
 \Delta_{U^g}=\mathcal U_g\Delta_U\mathcal U_g^{*}.
\end{equation}
Consequently, for every bounded Borel function \(f:[0,2\kappa]\to\mathbb C\),
\begin{equation}
\label{eq:ch4-functional-gauge-covariance}
 f(\Delta_{U^g})=\mathcal U_g f(\Delta_U)\mathcal U_g^{*}.
\end{equation}
\end{proposition}

\begin{proof}
For \(u\in\mathscr H_X\), direct substitution into \eqref{eq:ch4-connection-Laplacian} gives
\begin{align}
 (\Delta_{U^g}\mathcal U_gu)(x)
 &=\sum_{y\sim x}c_{xy}
 \left(g_xu(x)-g_xU_{xy}g_y^{*}g_yu(y)\right) \\
 &=g_x(\Delta_Uu)(x).
\end{align}
This proves \eqref{eq:ch4-Laplacian-gauge-covariance}.  Equation \eqref{eq:ch4-functional-gauge-covariance} follows from the unitary covariance of the spectral calculus \cite{ReedSimonI1980}.
\end{proof}

The same argument applies to a geometric reflection or any other unitary symmetry.  The following formulation will be used without further comment.

\begin{lemma}[Covariance of the functional calculus]
\label{lem:ch4-functional-covariance}
Let \(L_1,L_2\) be self-adjoint operators on finite-dimensional Hilbert spaces and let \(W\) be unitary with \(L_2=WL_1W^{*}\).  Then
\begin{equation}
\label{eq:ch4-functional-covariance-general}
 f(L_2)=Wf(L_1)W^{*}
\end{equation}
for every bounded Borel function \(f\).  In particular, gauge covariance and reflection covariance of a self-adjoint lattice operator pass to all of its spectral multipliers.
\end{lemma}

\begin{proof}
If \(E_{L_i}\) denotes the spectral measure of \(L_i\), unitary equivalence implies \(E_{L_2}(B)=WE_{L_1}(B)W^{*}\) for every Borel set \(B\).  Integrating \(f\) against the two spectral measures proves \eqref{eq:ch4-functional-covariance-general}.
\end{proof}

For later use, it is convenient to distinguish operator positivity from pointwise positivity preservation.  If \(L\ge0\), the spectral theorem implies \(e^{-tL}\ge0\) in the Hilbert-space operator order.  A connection heat semigroup need not preserve a pointwise cone because its fibers carry noncommuting unitary transports.  Nevertheless it is dominated by the scalar heat semigroup in the following precise sense.

\begin{theorem}[Discrete diamagnetic domination]
\label{thm:ch4-diamagnetic}
For every \(t\ge0\), \(u\in\mathscr H_X\), and \(x\in X\),
\begin{equation}
\label{eq:ch4-diamagnetic}
 \bigl\|(e^{-t\Delta_U}u)(x)\bigr\|
 \le (e^{-t\Delta_0}|u|)(x),
 \qquad
 |u|(x)=\|u(x)\|.
\end{equation}
If \(K_t^U(x,y):\mathscr V_y\to\mathscr V_x\) and \(p_t(x,y)\) denote the corresponding heat kernels, then
\begin{equation}
\label{eq:ch4-kernel-diamagnetic}
 \|K_t^U(x,y)\|\le p_t(x,y).
\end{equation}
\end{theorem}

\begin{proof}
Write \(\Delta_U=D-K_U\), where
\begin{equation}
\label{eq:ch4-D-K-decomposition}
 (Du)(x)=d_c(x)u(x),
 \qquad
 (K_Uu)(x)=\sum_{y\sim x}c_{xy}U_{xy}u(y).
\end{equation}
Let \(K_0\) be the scalar operator \((K_0f)(x)=\sum_{y\sim x}c_{xy}f(y)\).  Unitarity gives
\begin{equation}
\label{eq:ch4-K-domination}
 \|(K_Uu)(x)\|\le(K_0|u|)(x).
\end{equation}
Induction therefore yields \(\|(K_U^nu)(x)\|\le(K_0^n|u|)(x)\), and the norm-convergent exponential series gives
\begin{equation}
\label{eq:ch4-expK-domination}
 \|(e^{sK_U}u)(x)\|\le(e^{sK_0}|u|)(x)
 \qquad(s\ge0).
\end{equation}
The diagonal operator \(e^{-sD}\) acts by multiplication by the same nonnegative scalar on the vector-valued and scalar spaces.  The finite-dimensional Lie-Trotter product formula, applied to the bounded matrices \(-D\) and \(K_U\), gives
\begin{equation}
\label{eq:ch4-Trotter}
 e^{-t\Delta_U}
 =\lim_{n\to\infty}
 \left(e^{-tD/n}e^{tK_U/n}\right)^n.
\end{equation}
Applying \eqref{eq:ch4-expK-domination} at each factor and passing to the limit proves \eqref{eq:ch4-diamagnetic}.  To obtain \eqref{eq:ch4-kernel-diamagnetic}, apply \eqref{eq:ch4-diamagnetic} to a section supported at \(y\) with value \(v\in\mathscr V_y\), \(\|v\|=1\), and then take the supremum over \(v\).
\end{proof}
The finite graph setting permits an exact weighted-energy argument of Davies type \cite{Davies1989}.  It produces the natural off-diagonal exponent for a continuous-time jump process and, in the diffusive regime, the familiar Gaussian decay.  Unlike the formal estimate \(\exp[-d(E,F)^2/(4t)]\), which is characteristic of strongly local Dirichlet forms, the result below is valid at all distances for bounded graph Laplacians.

Let \(\varphi:X\to\mathbb R\) be one-Lipschitz with respect to the graph distance, and let \(M_{\alpha\varphi}\) denote multiplication by \(e^{\alpha\varphi}\).  Since \(X\) is finite, this is a bounded invertible operator for every \(\alpha\in\mathbb R\).  Put
\begin{equation}
\label{eq:ch4-conjugated-Laplacian}
 \Delta_{U,\alpha\varphi}
 =M_{\alpha\varphi}\Delta_UM_{-\alpha\varphi}.
\end{equation}

\begin{lemma}[Numerical-range estimate]
\label{lem:ch4-numerical-range}
For every \(u\in\mathscr H_X\) and \(\alpha\in\mathbb R\),
\begin{equation}
\label{eq:ch4-numerical-range}
 \operatorname{Re}\langle u,\Delta_{U,\alpha\varphi}u\rangle
 \ge-\omega(\alpha)\|u\|^2,
 \qquad
 \omega(\alpha)=\kappa\bigl(\cosh|\alpha|-1\bigr).
\end{equation}
\end{lemma}

\begin{proof}
For an unoriented edge \(\{x,y\}\), write \(\delta_{xy}=\varphi(x)-\varphi(y)\) and \(z_{xy}=\langle u(x),U_{xy}u(y)\rangle\).  The contribution of this edge to the real part of \(\langle u,\Delta_{U,\alpha\varphi}u\rangle\) is
\begin{equation}
\label{eq:ch4-conjugated-edge-contribution}
 c_{xy}\left(
 \|u(x)\|^2+\|u(y)\|^2
 -2\cosh(\alpha\delta_{xy})\operatorname{Re}z_{xy}
 \right).
\end{equation}
The corresponding contribution for \(\alpha=0\) is nonnegative by \eqref{eq:ch4-Laplacian-form}.  Since \(|\delta_{xy}|\le1\) and \(2|z_{xy}|\le\|u(x)\|^2+\|u(y)\|^2\), the difference between \eqref{eq:ch4-conjugated-edge-contribution} and its value at \(\alpha=0\) is bounded below by
\begin{equation}
\label{eq:ch4-edge-lower-bound}
 -c_{xy}\bigl(\cosh|\alpha|-1\bigr)
 \left(\|u(x)\|^2+\|u(y)\|^2\right).
\end{equation}
Summing over the unoriented edges gives
\begin{equation}
 \operatorname{Re}\langle u,\Delta_{U,\alpha\varphi}u\rangle
 \ge-\bigl(\cosh|\alpha|-1\bigr)
 \sum_xd_c(x)\|u(x)\|^2,
\end{equation}
which implies \eqref{eq:ch4-numerical-range} by \eqref{eq:ch4-weighted-degree}.
\end{proof}

\begin{proposition}[Exponentially weighted heat-semigroup bound]
\label{prop:ch4-weighted-heat}
For every \(t\ge0\), \(\alpha\in\mathbb R\), and one-Lipschitz \(\varphi\),
\begin{equation}
\label{eq:ch4-weighted-heat}
 \left\|M_{\alpha\varphi}e^{-t\Delta_U}M_{-\alpha\varphi}\right\|
 \le e^{t\omega(\alpha)}.
\end{equation}
\end{proposition}

\begin{proof}
Similarity and the power-series definition of the exponential give
\begin{equation}
 M_{\alpha\varphi}e^{-t\Delta_U}M_{-\alpha\varphi}
 =e^{-t\Delta_{U,\alpha\varphi}}.
\end{equation}
For \(v_0\in\mathscr H_X\), put \(v(t)=e^{-t\Delta_{U,\alpha\varphi}}v_0\).  Differentiating the squared norm and applying \cref{lem:ch4-numerical-range} yields
\begin{equation}
 \frac{d}{dt}\|v(t)\|^2
 =-2\operatorname{Re}\langle v(t),\Delta_{U,\alpha\varphi}v(t)\rangle
 \le2\omega(\alpha)\|v(t)\|^2.
\end{equation}
Gronwall's inequality gives \(\|v(t)\|\le e^{t\omega(\alpha)}\|v_0\|\), which is \eqref{eq:ch4-weighted-heat}.
\end{proof}

\begin{theorem}[Covariant graph heat-kernel off-diagonal estimate]
\label{thm:ch4-heat-offdiagonal}
\label{thm:DG}
Let \(E,F\subset X\), put \(r=d(E,F)\), and let \(t>0\).  Then, for every \(\alpha\ge0\),
\begin{equation}
\label{eq:ch4-fixed-alpha-heat}
 \|\mathbf 1_Ee^{-t\Delta_U}\mathbf 1_F\|
 \le\exp\left[-\alpha r+\kappa t(\cosh\alpha-1)\right].
\end{equation}
Equivalently, with
\begin{equation}
\label{eq:ch4-Psi-definition}
 \Psi(q)=q\operatorname{arsinh}q-\sqrt{1+q^2}+1
 \qquad(q\ge0),
\end{equation}
one has the optimized estimate
\begin{equation}
\label{eq:ch4-optimized-heat}
 \|\mathbf 1_Ee^{-t\Delta_U}\mathbf 1_F\|
 \le\exp\left[-\kappa t\Psi\left(\frac{r}{\kappa t}\right)\right].
\end{equation}
The convention is that the right-hand side equals zero when \(t=0\) and \(E\cap F=\varnothing\).
\end{theorem}

\begin{proof}
The function \(\varphi(x)=d(x,F)\) is one-Lipschitz, vanishes on \(F\), and satisfies \(\varphi\ge r\) on \(E\).  Thus
\begin{align}
 \mathbf 1_Ee^{-t\Delta_U}\mathbf 1_F
 &=\mathbf 1_EM_{-\alpha\varphi}
 \left(M_{\alpha\varphi}e^{-t\Delta_U}M_{-\alpha\varphi}\right)
 M_{\alpha\varphi}\mathbf 1_F.
\end{align}
The first multiplication operator has norm at most \(e^{-\alpha r}\) on \(\mathbf 1_E\mathscr H_X\), and the last is the identity on \(\mathbf 1_F\mathscr H_X\).  Proposition \ref{prop:ch4-weighted-heat} proves \eqref{eq:ch4-fixed-alpha-heat}.

To optimize, differentiate the exponent in \eqref{eq:ch4-fixed-alpha-heat}.  Its unique minimum on \([0,\infty)\) satisfies
\begin{equation}
 \kappa t\sinh\alpha=r,
 \qquad
 \alpha=\operatorname{arsinh}\left(\frac{r}{\kappa t}\right).
\end{equation}
Substitution and the identity \(\cosh(\operatorname{arsinh}q)=\sqrt{1+q^2}\) give \eqref{eq:ch4-optimized-heat}.
\end{proof}

\begin{corollary}[Diffusive and large-deviation regimes]
\label{cor:ch4-heat-regimes}
The function \(\Psi\) in \eqref{eq:ch4-Psi-definition} satisfies
\begin{equation}
\label{eq:ch4-Psi-integral}
 \Psi(q)=\int_0^q\operatorname{arsinh}s\,ds.
\end{equation}
If \(0\le q\le1\), then
\begin{equation}
\label{eq:ch4-Psi-Gaussian-lower}
 \Psi(q)\ge\frac{q^2}{2\sqrt2}.
\end{equation}
Consequently, when \(r\le\kappa t\),
\begin{equation}
\label{eq:ch4-Gaussian-regime}
 \|\mathbf 1_Ee^{-t\Delta_U}\mathbf 1_F\|
 \le\exp\left[-\frac{r^2}{2\sqrt2\,\kappa t}\right].
\end{equation}
For \(q\ge1\),
\begin{equation}
\label{eq:ch4-Psi-large-lower}
 \Psi(q)\ge q\log(2q)-q+1-\log2,
\end{equation}
which gives the corresponding Poisson-type large-deviation decay outside the diffusive regime.
\end{corollary}

\begin{proof}
Differentiation of \eqref{eq:ch4-Psi-definition} gives \(\Psi'(q)=\operatorname{arsinh}q\) and \(\Psi(0)=0\), proving \eqref{eq:ch4-Psi-integral}.  For \(0\le s\le1\),
\begin{equation}
 \operatorname{arsinh}s
 =\int_0^s\frac{du}{\sqrt{1+u^2}}
 \ge\frac{s}{\sqrt2}.
\end{equation}
Integrating proves \eqref{eq:ch4-Psi-Gaussian-lower}.  For \(s\ge1\),
\begin{equation}
 \operatorname{arsinh}s
 =\log\bigl(s+\sqrt{1+s^2}\bigr)
 \ge\log(2s).
\end{equation}
Using \eqref{eq:ch4-Psi-integral}, splitting the integral at one, and discarding the positive integral over \([0,1]\) gives
\begin{equation}
 \Psi(q)\ge\int_1^q\log(2s)\,ds
 =q\log(2q)-q+1-\log2,
\end{equation}
which is \eqref{eq:ch4-Psi-large-lower}.
\end{proof}

The preceding estimates are uniform in the connection because the background enters only through unitary transports.  They also yield the standard global smoothing estimates required for differentiated covariances.

\begin{proposition}[Spectral smoothing]
\label{prop:ch4-spectral-smoothing}
For every \(\sigma>0\) and \(t>0\),
\begin{equation}
\label{eq:ch4-spectral-smoothing}
 \|\Delta_U^{\sigma/2}e^{-t\Delta_U}\|
 \le\left(\frac{\sigma}{2et}\right)^{\sigma/2}.
\end{equation}
If \(D_U\) is any operator satisfying \(D_U^{*}D_U=\Delta_U\), then
\begin{equation}
\label{eq:ch4-gradient-smoothing}
 \|D_Ue^{-t\Delta_U}\|
 \le(2et)^{-1/2}.
\end{equation}
\end{proposition}

\begin{proof}
The spectral theorem gives
\begin{equation}
 \|\Delta_U^{\sigma/2}e^{-t\Delta_U}\|
 =\sup_{\lambda\in\operatorname{spec}(\Delta_U)}
 \lambda^{\sigma/2}e^{-t\lambda}
 \le\sup_{\lambda\ge0}\lambda^{\sigma/2}e^{-t\lambda}.
\end{equation}
The maximum occurs at \(\lambda=\sigma/(2t)\), which proves \eqref{eq:ch4-spectral-smoothing}.  Moreover,
\begin{align}
 \|D_Ue^{-t\Delta_U}\|^2
 &=\|(D_Ue^{-t\Delta_U})^{*}D_Ue^{-t\Delta_U}\| \\
 &=\|e^{-t\Delta_U}\Delta_Ue^{-t\Delta_U}\|
 =\|\Delta_Ue^{-2t\Delta_U}\|
 \le(2et)^{-1},
\end{align}
which is \eqref{eq:ch4-gradient-smoothing}.
\end{proof}
The heat-semigroup method is particularly well suited to positive Laplace mixtures.  Smooth symbols that are not completely monotone require a different localization mechanism.  For bounded finite-range operators, exponential conjugation gives a direct Combes-Thomas estimate of the type introduced in \cite{CombesThomas1973}.  The argument is included because the constants and their dependence on the hopping range will be needed below.

\Dtopic{technical.11}{Resolvent and spectral multiplier locality}
\begin{lemma}[Weighted conjugation of a finite-range operator]
\label{lem:ch4-weighted-conjugation}
Let \(H=H^{*}\in\mathcal B(\mathscr H_X)\), let \(R=\operatorname{prop}(H)<\infty\), and let \(\varphi:X\to\mathbb R\) be one-Lipschitz.  Then, for \(\alpha\ge0\),
\begin{equation}
\label{eq:ch4-weighted-conjugation}
 \left\|M_{\alpha\varphi}HM_{-\alpha\varphi}-H\right\|
 \le \mathcal J(H)\bigl(e^{\alpha R}-1\bigr).
\end{equation}
\end{lemma}

\begin{proof}
The block kernel of the difference in \eqref{eq:ch4-weighted-conjugation} is
\begin{equation}
 \left(e^{\alpha(\varphi(x)-\varphi(y))}-1\right)H(x,y).
\end{equation}
If \(H(x,y)\ne0\), then \(d(x,y)\le R\), hence
\begin{equation}
 \left|e^{\alpha(\varphi(x)-\varphi(y))}-1\right|
 \le e^{\alpha R}-1.
\end{equation}
Both the row and column Schur sums are therefore bounded by
\(\mathcal J(H)(e^{\alpha R}-1)\).  Lemma \ref{lem:ch4-block-Schur} proves the result.
\end{proof}

\begin{theorem}[Combes-Thomas resolvent estimate]
\label{thm:ch4-Combes-Thomas}
\label{thm:CT}
Let \(H=H^{*}\) have propagation at most \(R>0\) and put \(J=\mathcal J(H)\).  Let \(z\in\mathbb C\setminus\operatorname{spec}(H)\) and \(\delta=\operatorname{dist}(z,\operatorname{spec}(H))\).  If \(J>0\), define
\begin{equation}
\label{eq:ch4-Combes-alpha}
 \alpha_{\delta}
 =\frac1R\log\left(1+\frac{\delta}{2J}\right).
\end{equation}
Then, for all \(E,F\subset X\),
\begin{equation}
\label{eq:ch4-Combes-Thomas}
 \|\mathbf 1_E(H-z)^{-1}\mathbf 1_F\|
 \le\frac{2}{\delta}
 e^{-\alpha_{\delta}d(E,F)}.
\end{equation}
If \(J=0\), then \(H=0\), and the left-hand side vanishes whenever \(E\cap F=\varnothing\).
\end{theorem}

\begin{proof}
Assume \(J>0\).  For a fixed subset \(F\), let \(\varphi(x)=d(x,F)\) and put
\begin{equation}
 H_{\alpha}=M_{\alpha\varphi}HM_{-\alpha\varphi}.
\end{equation}
By \cref{lem:ch4-weighted-conjugation} and \eqref{eq:ch4-Combes-alpha},
\begin{equation}
\label{eq:ch4-CT-perturbation-size}
 \|H_{\alpha_{\delta}}-H\|\le\frac{\delta}{2}.
\end{equation}
Since \(\|(H-z)^{-1}\|=\delta^{-1}\), the factorization
\begin{equation}
 H_{\alpha_{\delta}}-z
 =\left[\mathbf 1+(H_{\alpha_{\delta}}-H)(H-z)^{-1}\right](H-z)
\end{equation}
shows that \(H_{\alpha_{\delta}}-z\) is invertible and
\begin{equation}
\label{eq:ch4-CT-conjugated-resolvent}
 \|(H_{\alpha_{\delta}}-z)^{-1}\|
 \le\frac{2}{\delta}.
\end{equation}
Similarity gives
\begin{equation}
 (H-z)^{-1}
 =M_{-\alpha_{\delta}\varphi}
 (H_{\alpha_{\delta}}-z)^{-1}
 M_{\alpha_{\delta}\varphi}.
\end{equation}
The rightmost multiplication operator is the identity on \(F\), whereas the leftmost has norm at most \(e^{-\alpha_{\delta}d(E,F)}\) on \(E\).  Combining this observation with \eqref{eq:ch4-CT-conjugated-resolvent} proves \eqref{eq:ch4-Combes-Thomas}.
\end{proof}

\begin{corollary}[Holomorphic multiplier locality]
\label{cor:ch4-holomorphic-locality}
Let \(H\) satisfy the assumptions of \cref{thm:ch4-Combes-Thomas} and suppose \(\mathcal J(H)>0\).  Let \(\Gamma\) be a closed rectifiable contour in the resolvent set of \(H\), with winding number one at each point of \(\operatorname{spec}(H)\).  Let \(D\subset\mathbb C\) be compact, contain \(\Gamma\), and contain every point off \(\Gamma\) where the winding number is nonzero.  Suppose that \(f\) is holomorphic in a neighborhood of \(D\).  Put
\begin{equation}
\label{eq:ch4-contour-distance}
 \delta_0=\inf_{z\in\Gamma}\operatorname{dist}(z,\operatorname{spec}(H))>0.
\end{equation}
Then
\begin{equation}
\label{eq:ch4-holomorphic-locality}
 \|\mathbf 1_Ef(H)\mathbf 1_F\|
 \le
 \frac{\operatorname{length}(\Gamma)}{\pi\delta_0}
 \sup_{z\in\Gamma}|f(z)|
 \exp\left[-\frac{d(E,F)}{R}
 \log\left(1+\frac{\delta_0}{2\mathcal J(H)}\right)\right].
\end{equation}
\end{corollary}

\begin{proof}
The holomorphic functional calculus gives
\begin{equation}
 f(H)=\frac{1}{2\pi i}\int_{\Gamma}f(z)(z-H)^{-1}\,dz.
\end{equation}
Apply \cref{thm:ch4-Combes-Thomas} pointwise on the contour, use \(\delta\ge\delta_0\), and estimate the contour integral in norm.  The factor \(2/\delta_0\) from \eqref{eq:ch4-Combes-Thomas} combines with \(1/(2\pi)\) to give the coefficient in \eqref{eq:ch4-holomorphic-locality}.
\end{proof}

Polynomial approximation provides a second locality principle that requires no positivity and no resolvent contour.

\begin{proposition}[Polynomial propagation and approximation]
\label{prop:ch4-polynomial-locality}
Let \(H=H^{*}\) have propagation at most \(R\), let \(f\) be continuous on an interval \(I\) containing \(\operatorname{spec}(H)\), and let
\begin{equation}
\label{eq:ch4-best-polynomial-error}
 E_n(f;I)=\inf_{p\in\mathbb C_n[\lambda]}
 \sup_{\lambda\in I}|f(\lambda)-p(\lambda)|,
\end{equation}
where \(\mathbb C_n[\lambda]\) is the space of polynomials of degree at most \(n\).  If \(d(E,F)>nR\), then
\begin{equation}
\label{eq:ch4-polynomial-locality}
 \|\mathbf 1_Ef(H)\mathbf 1_F\|
 \le E_n(f;I).
\end{equation}
\end{proposition}

\begin{proof}
The product rule for propagation gives \(\operatorname{prop}(H^k)\le kR\) by induction.  Hence \(\mathbf 1_Ep(H)\mathbf 1_F=0\) for every polynomial \(p\) of degree at most \(n\).  Therefore
\begin{equation}
 \|\mathbf 1_Ef(H)\mathbf 1_F\|
 =\|\mathbf 1_E(f(H)-p(H))\mathbf 1_F\|
 \le\|f(H)-p(H)\|.
\end{equation}
The continuous functional calculus gives
\begin{equation}
 \|f(H)-p(H)\|
 \le\sup_{\lambda\in I}|f(\lambda)-p(\lambda)|.
\end{equation}
Taking the infimum over \(p\) proves \eqref{eq:ch4-polynomial-locality}.
\end{proof}

When \(f\) is analytic in a complex neighborhood of \(I\), classical Bernstein-Chebyshev approximation gives \(E_n(f;I)\le C\rho^{-n}\) for some \(\rho>1\), and \cref{prop:ch4-polynomial-locality} yields exponential off-diagonal decay.  Precise constants in terms of a Bernstein ellipse can be found in \cite{Trefethen2019}.  For merely smooth symbols, Jackson-type estimates give the corresponding algebraic decay.  These approximation-theoretic conclusions concern locality only; they do not imply that \(f(H)\) is positive.

We now turn to the positive functional calculus.  A function \(f:(0,\infty)\to\mathbb R\) is completely monotone when \(f\in C^{\infty}(0,\infty)\) and \((-1)^nf^{(n)}\ge0\) for every \(n\ge0\).  Bernstein's theorem identifies these functions with positive Laplace transforms \cite{SchillingSongVondracek2012}.

\begin{theorem}[Bernstein representation]
\label{thm:ch4-Bernstein}
A function \(f:(0,\infty)\to[0,\infty)\) is completely monotone if and only if there is a unique positive Borel measure \(\rho\) on \([0,\infty)\) such that
\begin{equation}
\label{eq:ch4-Bernstein-representation}
 f(\lambda)=\int_{[0,\infty)}e^{-t\lambda}\,d\rho(t)
 \qquad(\lambda>0).
\end{equation}
The measure is finite precisely when \(f(0+)<\infty\), and then
\(\rho([0,\infty))=f(0+)\).
\end{theorem}

\begin{proof}
This is the Bernstein-Widder theorem; a complete proof and the uniqueness statement are given in \cite[Theorem~1.4]{SchillingSongVondracek2012}.  The identity for the total mass follows from monotone convergence as \(\lambda\downarrow0\).
\end{proof}

\begin{proposition}[Positive operator functional calculus]
\label{prop:ch4-positive-functional-calculus}
\label{prop:bernstein-positive}
\label{lem:CM}
Let \(L\ge0\) be self-adjoint on a Hilbert space and let \(f\) have the representation \eqref{eq:ch4-Bernstein-representation} with \(f(0+)<\infty\).  Set \(f(0)\equiv f(0+)\).  Then
\begin{equation}
\label{eq:ch4-positive-functional-calculus}
 f(L)=\int_{[0,\infty)}e^{-tL}\,d\rho(t)
\end{equation}
for a finite positive Borel measure \(\rho\), where the integral converges strongly.  The operator \(f(L)\) is bounded, self-adjoint, and positive in the operator order, with
\begin{equation}
\label{eq:ch4-positive-functional-norm}
 \|f(L)\|=\sup_{\lambda\in\operatorname{spec}(L)}f(\lambda)
 \le f(0+).
\end{equation}
If \(0\le f\le1\), then \(f(L)\) is a positive contraction.
\end{proposition}

\begin{proof}
By \cref{thm:ch4-Bernstein}, \(\rho([0,\infty))=f(0+)<\infty\).  Let \(E_L\) be the spectral measure of \(L\).  For \(u,v\) in the Hilbert space, Fubini's theorem for the product of the finite positive measure \(\rho\) with the finite complex spectral measure \(B\mapsto\langle u,E_L(B)v\rangle\) gives
\begin{align}
 \langle u,f(L)v\rangle
 &=\int_{[0,\infty)}f(\lambda)\,d\langle u,E_L(\lambda)v\rangle \\
 &=\int_{[0,\infty)}
   \left\langle u,e^{-tL}v\right\rangle d\rho(t).
\end{align}
The uniform bound \(\|e^{-tL}\|\le1\) and the finiteness of \(\rho\) justify the strong Bochner integral in \eqref{eq:ch4-positive-functional-calculus}.  Each \(e^{-tL}\) is a positive self-adjoint operator, so its positive integral is positive and self-adjoint.  The norm identity follows from the spectral theorem, and the remaining assertions are immediate.
\end{proof}

\begin{corollary}[No nonzero compactly supported completely monotone cutoff]
\label{cor:ch4-no-compact-CM}
If \(f\) is completely monotone, extends continuously to \([0,\infty)\), and is not identically zero, then
\begin{equation}
\label{eq:ch4-strict-CM-positive}
 f(\lambda)>0
 \qquad(\lambda\ge0).
\end{equation}
In particular, a nonzero completely monotone function cannot have compact support in \([0,\infty)\).
\end{corollary}

\begin{proof}
Let \(\rho\ne0\) be the representing measure.  For every finite \(t\) and every \(\lambda\ge0\), the integrand \(e^{-t\lambda}\) is strictly positive.  Its integral against a nonzero positive measure is therefore strictly positive.
\end{proof}

\begin{theorem}[Localization of completely monotone multipliers]
\label{thm:ch4-CM-localization}
\label{prop:exp-localization}
Let \(f\) have the representation \eqref{eq:ch4-Bernstein-representation} with a finite positive Borel measure \(\rho\), and define its exponential-moment function
\begin{equation}
\label{eq:ch4-rho-moment}
 M_{\rho}(s)=\int_{[0,\infty)}e^{st}\,d\rho(t)
 \in[0,\infty].
\end{equation}
For every \(\alpha\ge0\) such that \(M_{\rho}(\omega(\alpha))<\infty\),
\begin{equation}
\label{eq:ch4-CM-localization}
 \|\mathbf 1_Ef(\Delta_U)\mathbf 1_F\|
 \le e^{-\alpha d(E,F)}M_{\rho}(\omega(\alpha)),
 \qquad
 \omega(\alpha)=\kappa(\cosh\alpha-1).
\end{equation}
\end{theorem}

\begin{proof}
By \cref{prop:ch4-positive-functional-calculus} and \cref{thm:ch4-heat-offdiagonal},
\begin{align}
 \|\mathbf 1_Ef(\Delta_U)\mathbf 1_F\|
 &\le\int_{[0,\infty)}
 \|\mathbf 1_Ee^{-t\Delta_U}\mathbf 1_F\|\,d\rho(t) \\
 &\le e^{-\alpha d(E,F)}
 \int_{[0,\infty)}e^{t\omega(\alpha)}\,d\rho(t),
\end{align}
which is \eqref{eq:ch4-CM-localization}.
\end{proof}

\begin{corollary}[Massive resolvent and fractional covariance]
\label{cor:ch4-massive-resolvent-locality}
Let \(m>0\) and \(s>0\).  If \(\alpha\ge0\) satisfies \(\omega(\alpha)<m^2\), then
\begin{equation}
\label{eq:ch4-fractional-resolvent-locality}
 \left\|\mathbf 1_E(\Delta_U+m^2)^{-s}\mathbf 1_F\right\|
 \le
 e^{-\alpha d(E,F)}
 \bigl(m^2-\omega(\alpha)\bigr)^{-s}.
\end{equation}
In particular, for \(s=1\),
\begin{equation}
\label{eq:ch4-resolvent-locality-explicit}
 \left\|\mathbf 1_E(\Delta_U+m^2)^{-1}\mathbf 1_F\right\|
 \le
 \frac{e^{-\alpha d(E,F)}}{m^2-\kappa(\cosh\alpha-1)}.
\end{equation}
\end{corollary}

\begin{proof}
For \(\lambda\ge0\), the Gamma integral gives
\begin{equation}
\label{eq:ch4-Gamma-Laplace}
 (\lambda+m^2)^{-s}
 =\frac1{\Gamma(s)}\int_0^{\infty}
 t^{s-1}e^{-t(\lambda+m^2)}\,dt.
\end{equation}
The representing measure has density
\(\Gamma(s)^{-1}t^{s-1}e^{-m^2t}\).  Its exponential moment at \(\omega(\alpha)\) is
\begin{equation}
 \frac1{\Gamma(s)}\int_0^{\infty}
 t^{s-1}e^{-(m^2-\omega(\alpha))t}\,dt
 =\bigl(m^2-\omega(\alpha)\bigr)^{-s}.
\end{equation}
Apply \cref{thm:ch4-CM-localization}.
\end{proof}
Fix a scale factor \(\ell>1\) and a reference heat time \(\tau_0>0\).  Define intervals
\begin{equation}
\label{eq:ch4-heat-intervals}
 I_0=(0,\tau_0],
 \qquad
 I_j=(a_j,b_j]
 =\bigl(\tau_0\ell^{2(j-1)},\tau_0\ell^{2j}\bigr]
 \quad(j\ge1).
\end{equation}
These intervals form a disjoint partition of \((0,\infty)\).  Let \(m>0\) and put
\begin{equation}
\label{eq:ch4-massive-operator}
 M_U=\Delta_U+m^2\mathbf 1,
 \qquad
 C_U=M_U^{-1}.
\end{equation}

\Dtopic{technical.12}{Positive heat shells and finite-propagation approximations}
\begin{definition}[Heat-time covariance shells]
\label{def:ch4-heat-shells}
For \(j\ge0\), define
\begin{equation}
\label{eq:ch4-heat-shells}
 C_{j,U}=\int_{I_j}e^{-tM_U}\,dt.
\end{equation}
The integral is a norm-convergent Bochner integral.
\end{definition}

\begin{theorem}[Exact positive shell decomposition]
\label{thm:ch4-positive-shell-decomposition}
\label{prop:heat-shell}
The massive covariance admits the operator-norm convergent decomposition
\begin{equation}
\label{eq:ch4-positive-shell-decomposition}
 C_U=\sum_{j=0}^{\infty}C_{j,U}.
\end{equation}
Every shell is bounded, self-adjoint, and positive.  More precisely, if
\begin{equation}
\label{eq:ch4-shell-factor-map}
 B_{j,U}:\mathscr H_X\longrightarrow L^2(I_j;\mathscr H_X),
 \qquad
 (B_{j,U}u)(t)=e^{-tM_U/2}u,
\end{equation}
then
\begin{equation}
\label{eq:ch4-shell-factorization}
 C_{j,U}=B_{j,U}^{*}B_{j,U}.
\end{equation}
The shells are gauge covariant and inherit every unitary reflection covariance of \(\Delta_U\).
\end{theorem}

\begin{proof}
The spectral theorem gives the norm-convergent Laplace representation
\begin{equation}
\label{eq:ch4-resolvent-Laplace}
 M_U^{-1}=\int_0^{\infty}e^{-tM_U}\,dt,
\end{equation}
with tail estimate
\begin{equation}
\label{eq:ch4-resolvent-tail}
 \left\|\int_T^{\infty}e^{-tM_U}\,dt\right\|
 \le\int_T^{\infty}e^{-m^2t}\,dt
 =\frac{e^{-m^2T}}{m^2}.
\end{equation}
Partitioning the integral according to \eqref{eq:ch4-heat-intervals} proves \eqref{eq:ch4-positive-shell-decomposition}.  Positivity and self-adjointness follow either by integrating positive self-adjoint heat operators or from \eqref{eq:ch4-shell-factorization}.  To verify the factorization, note that
\begin{equation}
 B_{j,U}^{*}\Phi
 =\int_{I_j}e^{-tM_U/2}\Phi(t)\,dt,
\end{equation}
so
\begin{equation}
 B_{j,U}^{*}B_{j,U}u
 =\int_{I_j}e^{-tM_U}u\,dt=C_{j,U}u.
\end{equation}
Gauge and reflection covariance follow from \cref{lem:ch4-functional-covariance} applied under the integral.
\end{proof}

\begin{proposition}[Scalar heat shells have global support]
\label{prop:ch4-scalar-global-support}
Let \(\Delta_0\) be the scalar Laplacian on the connected graph \(\Gamma\).  If \(p_t(x,y)\) is the coordinate kernel of \(e^{-t\Delta_0}\), then
\begin{equation}
\label{eq:ch4-strict-scalar-heat-kernel}
 p_t(x,y)>0
 \qquad
 (t>0,\ x,y\in X).
\end{equation}
Consequently, the scalar massive shell
\begin{equation}
\label{eq:ch4-scalar-shell-kernel}
 C_{j,0}(x,y)=\int_{I_j}e^{-m^2t}p_t(x,y)\,dt
\end{equation}
is strictly positive for every pair of vertices.  In particular, on a family of connected graphs whose diameters tend to infinity, the heat-time shell construction cannot have a propagation bound independent of the graph.
\end{proposition}

\begin{proof}
Set \(B=\kappa\mathbf 1-\Delta_0\).  In the canonical basis of functions on \(X\), the matrix entries of \(B\) are
\begin{equation}
\label{eq:ch4-uniformized-generator}
 B(x,y)=
 \begin{cases}
  c_{xy},&x\sim y,\\
  \kappa-d_c(x),&x=y,\\
  0,&\text{otherwise}.
 \end{cases}
\end{equation}
Thus every matrix entry of \(B\) is nonnegative.  Since \(\Delta_0=\kappa\mathbf 1-B\),
\begin{equation}
\label{eq:ch4-uniformization}
 e^{-t\Delta_0}=e^{-\kappa t}e^{tB}
 =e^{-\kappa t}\sum_{n=0}^{\infty}\frac{t^n}{n!}B^n.
\end{equation}
If \(x\ne y\), choose a path \(y=x_0,x_1,\ldots,x_N=x\).  The summand in the matrix product corresponding to this path gives
\begin{equation}
\label{eq:ch4-path-positive-entry}
 (B^N)(x,y)
 \ge \prod_{k=0}^{N-1}c_{x_{k+1}x_k}>0.
\end{equation}
The \(N\)-th term of \eqref{eq:ch4-uniformization} therefore proves \eqref{eq:ch4-strict-scalar-heat-kernel}.  For \(x=y\), the zeroth term is positive.  Equation \eqref{eq:ch4-scalar-shell-kernel} is an integral over an interval of positive length of a strictly positive continuous function, and is therefore positive.  A kernel that is nonzero for every pair has propagation equal to the diameter of the graph, which proves the final assertion.
\end{proof}

\begin{proposition}[Scale-explicit shell localization]
\label{prop:ch4-shell-localization}
For every \(\alpha\ge0\),
\begin{equation}
\label{eq:ch4-shell-fixed-alpha}
 \|\mathbf 1_EC_{j,U}\mathbf 1_F\|
 \le e^{-\alpha r}
 \int_{I_j}e^{-[m^2-\omega(\alpha)]t}\,dt,
 \qquad
 r=d(E,F).
\end{equation}
For \(j\ge1\), one also has
\begin{equation}
\label{eq:ch4-shell-optimized}
 \|\mathbf 1_EC_{j,U}\mathbf 1_F\|
 \le |I_j|e^{-m^2a_j}
 \exp\left[-\kappa b_j\Psi\left(\frac{r}{\kappa b_j}\right)\right].
\end{equation}
The same estimate holds for \(j=0\) with \(a_0=0\) and \(b_0=\tau_0\).  In the diffusive regime \(r\le\kappa b_j\),
\begin{equation}
\label{eq:ch4-shell-Gaussian}
 \|\mathbf 1_EC_{j,U}\mathbf 1_F\|
 \le |I_j|e^{-m^2a_j}
 \exp\left[-\frac{r^2}{2\sqrt2\,\kappa b_j}\right].
\end{equation}
Thus the natural localization length of the \(j\)-th shell is of order \(\sqrt{\kappa b_j}\asymp\ell^j\).
\end{proposition}

\begin{proof}
Equation \eqref{eq:ch4-shell-fixed-alpha} follows by integrating \eqref{eq:ch4-fixed-alpha-heat} with the additional factor \(e^{-m^2t}\).  For the optimized estimate, define
\begin{equation}
 F_r(t)=\kappa t\Psi\left(\frac{r}{\kappa t}\right).
\end{equation}
Using \(\Psi'(q)=\operatorname{arsinh}q\), one computes
\begin{equation}
 F_r'(t)
 =\kappa\left[\Psi(q)-q\Psi'(q)\right]
 =\kappa\left[1-\sqrt{1+q^2}\right]\le0,
 \qquad q=\frac{r}{\kappa t}.
\end{equation}
Hence the heat-kernel bound in \eqref{eq:ch4-optimized-heat} is largest on \(I_j\) at \(t=b_j\).  The mass factor is at most \(e^{-m^2a_j}\), which proves \eqref{eq:ch4-shell-optimized}.  Equation \eqref{eq:ch4-shell-Gaussian} follows from \eqref{eq:ch4-Psi-Gaussian-lower}.
\end{proof}

\begin{proposition}[Shell smoothing bounds]
\label{prop:ch4-shell-smoothing}
For \(\sigma>0\) and \(j\ge1\),
\begin{equation}
\label{eq:ch4-shell-smoothing}
 \|\Delta_U^{\sigma/2}C_{j,U}\|
 \le\left(\frac{\sigma}{2e}\right)^{\sigma/2}
 \int_{a_j}^{b_j}t^{-\sigma/2}e^{-m^2t}\,dt.
\end{equation}
If \(D_U^{*}D_U=\Delta_U\), then
\begin{equation}
\label{eq:ch4-shell-gradient}
 \|D_UC_{j,U}\|
 \le(2e)^{-1/2}\int_{a_j}^{b_j}t^{-1/2}e^{-m^2t}\,dt.
\end{equation}
For the ultraviolet shell \(j=0\), one has the finite-cutoff bound
\begin{equation}
\label{eq:ch4-UV-shell-smoothing}
 \|\Delta_U^{\sigma/2}C_{0,U}\|
 \le(2\kappa)^{\sigma/2}|I_0|.
\end{equation}
\end{proposition}

\begin{proof}
Because \(M_U\) commutes with \(\Delta_U\), \cref{prop:ch4-spectral-smoothing} gives
\begin{equation}
 \|\Delta_U^{\sigma/2}e^{-tM_U}\|
 =e^{-m^2t}\|\Delta_U^{\sigma/2}e^{-t\Delta_U}\|
 \le e^{-m^2t}
 \left(\frac{\sigma}{2et}\right)^{\sigma/2}.
\end{equation}
Integration over \(I_j\) proves \eqref{eq:ch4-shell-smoothing}.  The proof of \eqref{eq:ch4-shell-gradient} is identical, using \eqref{eq:ch4-gradient-smoothing}.  Finally, \eqref{eq:ch4-Laplacian-norm-bound} and \(\|e^{-tM_U}\|\le1\) imply \eqref{eq:ch4-UV-shell-smoothing}.
\end{proof}

The massless Green operator exists on the orthogonal complement of the covariantly constant modes, but its large-time control depends on the first positive eigenvalue and is therefore not automatically uniform in volume.

\begin{corollary}[Massless pseudoinverse in finite volume]
\label{cor:ch4-massless-pseudoinverse}
Let \(P_U\) be the orthogonal projection onto \(\ker\Delta_U\) and put \(Q_U=\mathbf 1-P_U\).  Assume that \(Q_U\mathscr H_X\neq\{0\}\), and let
\begin{equation}
\label{eq:ch4-positive-eigenvalue}
 \lambda_{+,U}=\min\bigl(\operatorname{spec}(\Delta_U)\setminus\{0\}\bigr)>0.
\end{equation}
Then the Moore-Penrose inverse is
\begin{equation}
\label{eq:ch4-pseudoinverse-heat}
 \Delta_U^{\dagger}
 =\int_0^{\infty}e^{-t\Delta_U}Q_U\,dt
 =\sum_{j=0}^{\infty}\int_{I_j}e^{-t\Delta_U}Q_U\,dt,
\end{equation}
with convergence in operator norm.  The tail beyond time \(T\) is bounded by
\begin{equation}
\label{eq:ch4-pseudoinverse-tail}
 \left\|\int_T^{\infty}e^{-t\Delta_U}Q_U\,dt\right\|
 \le\frac{e^{-\lambda_{+,U}T}}{\lambda_{+,U}}.
\end{equation}
\end{corollary}

\begin{proof}
On \(Q_U\mathscr H_X\), the spectrum of \(\Delta_U\) lies in \([\lambda_{+,U},2\kappa]\).  The spectral theorem therefore gives
\begin{equation}
 \int_0^{\infty}e^{-t\lambda}\,dt=\lambda^{-1}
\end{equation}
for every spectral value on this subspace, proving \eqref{eq:ch4-pseudoinverse-heat}.  The same spectral bound yields \eqref{eq:ch4-pseudoinverse-tail}.
\end{proof}

\begin{remark}
The constant in \eqref{eq:ch4-pseudoinverse-tail} deteriorates when \(\lambda_{+,U}\) tends to zero.  Finite-dimensional compactness therefore supplies no volume-uniform massless decomposition.  Any later use of the massless pseudoinverse must prove a uniform lower bound or introduce a separate infrared construction.
\end{remark}
The heat shells in \cref{thm:ch4-positive-shell-decomposition} are exactly positive and have exponentially or superexponentially decaying tails, but they are not of exact finite range.  Exact finite propagation can be recovered at arbitrary operator-norm accuracy by polynomial approximation.  The construction preserves positivity and covariance and leaves a positive remainder.

For a fixed shell, define its scalar spectral function on \([0,2\kappa]\) by
\begin{equation}
\label{eq:ch4-shell-spectral-function}
 c_j(\lambda)=\int_{I_j}e^{-t(\lambda+m^2)}\,dt.
\end{equation}
Then \(C_{j,U}=c_j(\Delta_U)\), and \(c_j(\lambda)>0\) on the whole interval.

\begin{lemma}[Analytic square root of a heat shell]
\label{lem:ch4-shell-square-root}
For every \(j\ge0\), the function
\begin{equation}
\label{eq:ch4-shell-root}
 g_j(\lambda)=\sqrt{c_j(\lambda)}
\end{equation}
with the positive real square root on \([0,2\kappa]\) extends holomorphically to a complex neighborhood of that interval.  Moreover,
\begin{equation}
\label{eq:ch4-shell-root-min}
 \gamma_j=\min_{0\le\lambda\le2\kappa}g_j(\lambda)>0.
\end{equation}
\end{lemma}

\begin{proof}
The function \(c_j\) is entire because it is an integral over a bounded interval of the entire function \(e^{-t(\lambda+m^2)}\).  It is strictly positive on the compact real interval \([0,2\kappa]\), which proves \eqref{eq:ch4-shell-root-min}.  By uniform continuity, there is a simply connected open neighborhood \(\mathscr U_j\) of the interval on which \(c_j\) has no zeros.  A nonvanishing holomorphic function on a simply connected domain has a holomorphic logarithm.  Thus
\begin{equation}
 g_j(z)=\exp\left(\frac12\log c_j(z)\right)
\end{equation}
provides the required extension after choosing the branch that is positive on the real interval.
\end{proof}

\begin{theorem}[Positive finite-propagation approximation of one shell]
\label{thm:ch4-positive-polynomial-shell}
Fix \(j\ge0\) and \(0<\varepsilon<\gamma_j/2\).  There is a real polynomial \(p_{j,n}\) of some finite degree \(n\) such that
\begin{equation}
\label{eq:ch4-root-polynomial-approx}
 \sup_{0\le\lambda\le2\kappa}
 |p_{j,n}(\lambda)-g_j(\lambda)|\le\varepsilon.
\end{equation}
Define
\begin{equation}
\label{eq:ch4-scaled-polynomial}
 q_{j,n}(\lambda)
 =\frac{p_{j,n}(\lambda)}{1+\varepsilon/\gamma_j},
 \qquad
 D_{j,U}^{(n)}=q_{j,n}(\Delta_U)^2.
\end{equation}
Then
\begin{equation}
\label{eq:ch4-positive-order-shell}
 0\le D_{j,U}^{(n)}\le C_{j,U},
\end{equation}
\begin{equation}
\label{eq:ch4-polynomial-shell-propagation}
 \operatorname{prop}(D_{j,U}^{(n)})\le2n,
\end{equation}
and the positive remainder
\begin{equation}
\label{eq:ch4-shell-positive-remainder}
 R_{j,U}^{(n)}=C_{j,U}-D_{j,U}^{(n)}
\end{equation}
satisfies
\begin{equation}
\label{eq:ch4-shell-remainder-bound}
 \|R_{j,U}^{(n)}\|
 \le
 2\|g_j\|_{\infty}
 \frac{\varepsilon+\varepsilon\|g_j\|_{\infty}/\gamma_j}
 {1+\varepsilon/\gamma_j}.
\end{equation}
The operators \(D_{j,U}^{(n)}\) and \(R_{j,U}^{(n)}\) are gauge covariant and inherit every unitary reflection covariance of \(\Delta_U\).
\end{theorem}

\begin{proof}
The existence of a polynomial satisfying \eqref{eq:ch4-root-polynomial-approx} follows from the Weierstrass approximation theorem.  Since \(g_j\) extends holomorphically to a neighborhood of the interval, one may moreover choose polynomials with geometric convergence by the Bernstein-Chebyshev theorem \cite{Trefethen2019}.  Replacing a complex approximant by its real part on the real axis gives a real polynomial with the same error bound.

The inequality \(p_{j,n}\ge g_j-\varepsilon>0\) holds on \([0,2\kappa]\).  Put \(s=\varepsilon/\gamma_j\).  Since \(g_j\ge\gamma_j\),
\begin{equation}
 p_{j,n}\le g_j+\varepsilon
 \le g_j+sg_j=(1+s)g_j.
\end{equation}
Thus \(0<q_{j,n}\le g_j\) pointwise on the spectral interval.  Spectral calculus gives
\begin{equation}
 0\le q_{j,n}(\Delta_U)^2
 \le g_j(\Delta_U)^2=c_j(\Delta_U)=C_{j,U},
\end{equation}
which proves \eqref{eq:ch4-positive-order-shell}.  Since \(\Delta_U\) has propagation at most one, the polynomial \(q_{j,n}(\Delta_U)\) has propagation at most \(n\); its square has propagation at most \(2n\), proving \eqref{eq:ch4-polynomial-shell-propagation}.

For the norm bound, observe that \(0\le q_{j,n}\le g_j\) and
\begin{equation}
 0\le g_j-q_{j,n}
 =\frac{(1+s)g_j-p_{j,n}}{1+s}
 \le\frac{sg_j+\varepsilon}{1+s}.
\end{equation}
Therefore
\begin{align}
 0\le g_j^2-q_{j,n}^2
 &=(g_j-q_{j,n})(g_j+q_{j,n}) \\
 &\le
 2\|g_j\|_{\infty}
 \frac{s\|g_j\|_{\infty}+\varepsilon}{1+s}.
\end{align}
Taking the supremum over the spectral interval yields \eqref{eq:ch4-shell-remainder-bound}.  Covariance follows because both operators are Borel functions of \(\Delta_U\).
\end{proof}

\begin{corollary}[Global positive finite-propagation approximation]
\label{cor:ch4-global-finite-propagation}
For every \(\epsilon>0\), there are an integer \(J\ge0\), integers \(n_0,\ldots,n_J\), positive finite-propagation operators \(D_{j,U}\), and a positive operator \(\mathcal R_U\) such that
\begin{equation}
\label{eq:ch4-global-finite-propagation}
 C_U=\sum_{j=0}^{J}D_{j,U}+\mathcal R_U,
\end{equation}
\begin{equation}
\label{eq:ch4-global-remainder}
 0\le\mathcal R_U,
 \qquad
 \|\mathcal R_U\|\le\epsilon,
\end{equation}
and
\begin{equation}
\label{eq:ch4-global-range}
 \operatorname{prop}(D_{j,U})\le2n_j.
\end{equation}
All terms are gauge covariant and reflection covariant.  The estimates are uniform in the connection \(U\) for a fixed weighted graph.
\end{corollary}

\begin{proof}
By \eqref{eq:ch4-resolvent-tail}, choose \(J\) so large that
\begin{equation}
 \left\|\sum_{j>J}C_{j,U}\right\|
 \le\frac{e^{-m^2b_J}}{m^2}\le\frac{\epsilon}{2}.
\end{equation}
For each \(0\le j\le J\), apply \cref{thm:ch4-positive-polynomial-shell} with an approximation tolerance chosen so that the resulting positive remainder has norm at most \(\epsilon/[2(J+1)]\).  Put \(D_{j,U}=D_{j,U}^{(n_j)}\) and define
\begin{equation}
 \mathcal R_U
 =\sum_{j=0}^{J}R_{j,U}^{(n_j)}+
  \sum_{j>J}C_{j,U}.
\end{equation}
Every summand is positive, so \(\mathcal R_U\ge0\), and the norm bound follows by the triangle inequality.  The covariance assertions follow term by term.
\end{proof}

\begin{theorem}[Positive multiscale decomposition at finite cutoff]
\label{thm:positive-frd}
For every finite weighted graph, every unitary connection \(U\), and every mass \(m>0\), the covariance \(C_U=(\Delta_U+m^2)^{-1}\) has the exact operator-norm convergent decomposition
\begin{equation}
\label{eq:ch4-compatible-positive-frd}
 C_U=\sum_{j=0}^{\infty}C_{j,U},
\end{equation}
where every \(C_{j,U}\) is positive, gauge covariant, reflection covariant, smoothing, and satisfies the scale-locality estimates \eqref{eq:ch4-shell-fixed-alpha}-\eqref{eq:ch4-shell-Gaussian}.  Moreover, for every \(\epsilon>0\), the same covariance has a representation
\begin{equation}
\label{eq:ch4-compatible-finite-propagation}
 C_U=\sum_{j=0}^{J}D_{j,U}+\mathcal R_U,
\qquad
 D_{j,U}\ge0,
\quad
 \operatorname{prop}(D_{j,U})<\infty,
\quad
 \mathcal R_U\ge0,
\quad
 \|\mathcal R_U\|\le\epsilon.
\end{equation}
All constants in these statements are independent of the connection on the fixed graph.
\end{theorem}

\begin{proof}
The exact shell decomposition and its covariance, positivity, smoothing, and localization properties are \cref{thm:ch4-positive-shell-decomposition,prop:ch4-shell-localization,prop:ch4-shell-smoothing}.  The finite-propagation approximation with positive remainder is \cref{cor:ch4-global-finite-propagation}.
\end{proof}

\begin{remark}
The conclusion of \cref{cor:ch4-global-finite-propagation} is an approximation theorem, not an exact scale-optimal finite-range decomposition.  The degrees \(n_j\) may depend strongly on the shell and the target accuracy, and the positive remainder, although arbitrarily small in operator norm, is not of finite range.  The exact scalar decompositions in \cite{BGM2004,Bauerschmidt2013} obtain stronger support and regularity properties from additional structure.  A non-Abelian renormalization group that requires exact finite-range independence must either verify the hypotheses of such a theorem for its covariant fluctuation operator or prove a new covariant analogue.  A later argument may use the exponentially localized heat shells only after proving that its own Banach norm is stable under the displayed tails and after carrying those tails through every polymer and renormalization-group estimate.
\end{remark}

The construction is useful in a nonlinear renormalization group only if its dependence on the background connection can be controlled.  The perturbation identities below are finite-dimensional instances of the semigroup and analytic perturbation formulas developed systematically in \cite{Kato1995}.  The following results give global and localized perturbation estimates.  Because a direct distance between two connections depends on the choice of trivialization, the final statement is expressed in a gauge-orbit distance.
Let \(U\) and \(V\) be two unitary connections on the same weighted graph and bundle.  Define
\begin{equation}
\label{eq:ch4-connection-distance}
 \varepsilon(U,V)=\max_{x\sim y}\|U_{xy}-V_{xy}\|.
\end{equation}

\Dtopic{technical.13}{Dependence on the background connection}
\begin{lemma}[Lipschitz dependence of the Laplacian]
\label{lem:ch4-Laplacian-Lipschitz}
The difference \(K_{U,V}=\Delta_U-\Delta_V\) satisfies
\begin{equation}
\label{eq:ch4-Laplacian-Lipschitz}
 \|K_{U,V}\|\le\kappa\varepsilon(U,V).
\end{equation}
If \(U\) and \(V\) agree on every edge not incident to a vertex set \(S\), then
\begin{equation}
\label{eq:ch4-perturbation-support}
 K_{U,V}=\mathbf 1_SK_{U,V}\mathbf 1_S,
\end{equation}
where \(S\) is enlarged, if necessary, to contain both endpoints of every edge on which the two connections differ.
\end{lemma}

\begin{proof}
The diagonal degree terms in \(\Delta_U\) and \(\Delta_V\) cancel.  For adjacent vertices,
\begin{equation}
 K_{U,V}(x,y)=-c_{xy}(U_{xy}-V_{xy}),
\end{equation}
whereas all other blocks vanish.  The row Schur sum is at most
\begin{equation}
 \sum_{y\sim x}c_{xy}\|U_{xy}-V_{xy}\|
 \le d_c(x)\varepsilon(U,V)
 \le\kappa\varepsilon(U,V).
\end{equation}
The operator is self-adjoint, so the column bound is identical.  Lemma \ref{lem:ch4-block-Schur} proves \eqref{eq:ch4-Laplacian-Lipschitz}.  The support assertion follows directly from the block kernel.
\end{proof}

\begin{lemma}[Duhamel formula]
\label{lem:ch4-Duhamel}
Let \(A\) and \(B\) be bounded operators.  Then
\begin{equation}
\label{eq:ch4-Duhamel}
 e^{-tA}-e^{-tB}
 =-\int_0^t e^{-(t-s)A}(A-B)e^{-sB}\,ds.
\end{equation}
If \(A\) and \(B\) are nonnegative and self-adjoint, then
\begin{equation}
\label{eq:ch4-Duhamel-norm}
 \|e^{-tA}-e^{-tB}\|
 \le t\|A-B\|.
\end{equation}
\end{lemma}

\begin{proof}
The function \(F(s)=e^{-(t-s)A}e^{-sB}\) is continuously differentiable and
\begin{equation}
 F'(s)=e^{-(t-s)A}(A-B)e^{-sB}.
\end{equation}
Integrating from zero to \(t\) gives
\begin{equation}
 e^{-tB}-e^{-tA}
 =\int_0^t e^{-(t-s)A}(A-B)e^{-sB}\,ds,
\end{equation}
which is \eqref{eq:ch4-Duhamel}.  If \(A,B\ge0\), both semigroups are contractions, and taking norms under the integral proves \eqref{eq:ch4-Duhamel-norm}.
\end{proof}

\begin{proposition}[Global shell stability]
\label{prop:ch4-global-shell-stability}
\label{lem:background-stability}
For every \(j\ge0\),
\begin{equation}
\label{eq:ch4-global-shell-stability}
 \|C_{j,U}-C_{j,V}\|
 \le\|\Delta_U-\Delta_V\|
 \int_{I_j}t e^{-m^2t}\,dt.
\end{equation}
Consequently,
\begin{equation}
\label{eq:ch4-global-shell-stability-connection}
 \|C_{j,U}-C_{j,V}\|
 \le\kappa\varepsilon(U,V)
 \int_{I_j}t e^{-m^2t}\,dt.
\end{equation}
The full resolvents satisfy
\begin{equation}
\label{eq:ch4-resolvent-identity-bound}
 \|C_U-C_V\|
 \le m^{-4}\|\Delta_U-\Delta_V\|.
\end{equation}
\end{proposition}

\begin{proof}
Apply \cref{lem:ch4-Duhamel} to \(A=\Delta_U\) and \(B=\Delta_V\), multiply by \(e^{-m^2t}\), and integrate over \(I_j\).  This proves \eqref{eq:ch4-global-shell-stability}; \eqref{eq:ch4-global-shell-stability-connection} follows from \cref{lem:ch4-Laplacian-Lipschitz}.  The resolvent identity gives
\begin{equation}
 C_U-C_V
 =C_U(\Delta_V-\Delta_U)C_V.
\end{equation}
Since \(\|C_U\|,\|C_V\|\le m^{-2}\), one obtains \eqref{eq:ch4-resolvent-identity-bound}.
\end{proof}

\begin{theorem}[Localized response to a local background perturbation]
\label{thm:ch4-local-background-stability}
Assume that \(K_{U,V}=\Delta_U-\Delta_V=\mathbf 1_SK_{U,V}\mathbf 1_S\).  Then, for every \(\alpha\ge0\),
\begin{align}
\label{eq:ch4-local-background-stability}
 &\|\mathbf 1_E(C_{j,U}-C_{j,V})\mathbf 1_F\| \\
 &\qquad\le
 \|K_{U,V}\|
 e^{-\alpha[d(E,S)+d(S,F)]}
 \int_{I_j}t e^{-[m^2-\omega(\alpha)]t}\,dt.
\end{align}
Whenever \(\omega(\alpha)<m^2\), the same estimate for the full resolvent is
\begin{equation}
\label{eq:ch4-local-resolvent-stability}
 \|\mathbf 1_E(C_U-C_V)\mathbf 1_F\|
 \le
 \frac{\|K_{U,V}\|}{[m^2-\omega(\alpha)]^2}
 e^{-\alpha[d(E,S)+d(S,F)]}.
\end{equation}
\end{theorem}

\begin{proof}
Duhamel's formula and \eqref{eq:ch4-perturbation-support} give
\begin{align}
 \mathbf 1_E(C_{j,U}-C_{j,V})\mathbf 1_F
 &=-\int_{I_j}e^{-m^2t}\int_0^t
 \mathbf 1_Ee^{-(t-s)\Delta_U}\mathbf 1_S
 K_{U,V} \\
 &\hspace{39mm}\cdot
 \mathbf 1_Se^{-s\Delta_V}\mathbf 1_F\,ds\,dt.
\end{align}
Apply \eqref{eq:ch4-fixed-alpha-heat} separately to the two semigroups.  Their product is bounded by
\begin{equation}
 e^{-\alpha[d(E,S)+d(S,F)]}
 e^{(t-s)\omega(\alpha)}e^{s\omega(\alpha)}
 =e^{-\alpha[d(E,S)+d(S,F)]}e^{t\omega(\alpha)}.
\end{equation}
Integration over \(s\in[0,t]\) produces the factor \(t\) and proves \eqref{eq:ch4-local-background-stability}.  Summing the shell intervals is equivalent to integrating \(t\) over \((0,\infty)\).  If \(m^2>\omega(\alpha)\),
\begin{equation}
 \int_0^{\infty}t e^{-[m^2-\omega(\alpha)]t}\,dt
 =[m^2-\omega(\alpha)]^{-2},
\end{equation}
which proves \eqref{eq:ch4-local-resolvent-stability}.
\end{proof}

\begin{proposition}[Differentiability along a connection path]
\label{prop:ch4-path-differentiability}
Let \(s\mapsto U(s)\) be a \(C^1\) path of connections, and suppose that \(s\mapsto\Delta_{U(s)}\) is differentiable in operator norm with derivative \(\dot\Delta_s\).  Then
\begin{equation}
\label{eq:ch4-semigroup-derivative}
 \frac{d}{ds}e^{-t\Delta_{U(s)}}
 =-\int_0^t e^{-(t-r)\Delta_{U(s)}}
 \dot\Delta_s e^{-r\Delta_{U(s)}}\,dr
\end{equation}
with convergence in operator norm, and
\begin{equation}
\label{eq:ch4-shell-derivative}
 \frac{d}{ds}C_{j,U(s)}
 =-\int_{I_j}e^{-m^2t}\int_0^t
 e^{-(t-r)\Delta_{U(s)}}
 \dot\Delta_s e^{-r\Delta_{U(s)}}\,dr\,dt.
\end{equation}
In particular,
\begin{equation}
\label{eq:ch4-shell-derivative-bound}
 \left\|\frac{d}{ds}C_{j,U(s)}\right\|
 \le\|\dot\Delta_s\|
 \int_{I_j}t e^{-m^2t}\,dt.
\end{equation}
\end{proposition}

\begin{proof}
Apply \eqref{eq:ch4-Duhamel} with \(A=\Delta_{U(s+h)}\) and \(B=\Delta_{U(s)}\), divide by \(h\), and pass to the limit in operator norm.  The convergence is justified by the norm differentiability of \(\Delta_{U(s)}\), the contraction bound for the semigroups, and dominated convergence on the finite interval \([0,t]\).  This proves \eqref{eq:ch4-semigroup-derivative}.  Integration over \(I_j\), again justified by dominated convergence, gives \eqref{eq:ch4-shell-derivative}.  The norm bound follows from semigroup contractivity.
\end{proof}

The preceding estimates are stated in a fixed bundle trivialization.  Gauge covariance produces an intrinsic orbit-space formulation.  Define
\begin{equation}
\label{eq:ch4-orbit-distance}
 d_{\mathcal G}(U,V)
 =\inf_g\max_{x\sim y}
 \|U_{xy}-g_xV_{xy}g_y^{*}\|,
\end{equation}
where the infimum is over all unitary gauge transformations.  The gauge group is compact, so the infimum is attained.

\begin{corollary}[Gauge-orbit Lipschitz estimate]
\label{cor:ch4-orbit-Lipschitz}
For every \(j\ge0\),
\begin{equation}
\label{eq:ch4-orbit-Lipschitz}
 \inf_g
 \|C_{j,U}-\mathcal U_gC_{j,V}\mathcal U_g^{*}\|
 \le
 \kappa d_{\mathcal G}(U,V)
 \int_{I_j}t e^{-m^2t}\,dt.
\end{equation}
\end{corollary}

\begin{proof}
By gauge covariance,
\begin{equation}
 \mathcal U_gC_{j,V}\mathcal U_g^{*}=C_{j,V^g}.
\end{equation}
Apply \eqref{eq:ch4-global-shell-stability-connection} to \(U\) and \(V^g\), and then minimize over \(g\).
\end{proof}
The results of this section provide an unconditional positive and local spectral calculus for every finite connection Laplacian with uniformly bounded conductance degree.  The massive covariance is decomposed exactly into positive heat-time shells.  Every shell is gauge covariant, reflection covariant, smoothing, and localized on its natural diffusive scale.  Completely monotone multipliers are positive because they are positive heat-semigroup mixtures, while holomorphic and polynomial functional calculi provide locality without changing the sign structure.  Local changes of the background have an exponentially localized influence, and the dependence on the gauge orbit is Lipschitz in the intrinsic distance \eqref{eq:ch4-orbit-distance}.

Two limitations are mathematically substantive.  First, the shell decomposition is exponentially localized rather than exactly finite range.  Corollary \ref{cor:ch4-global-finite-propagation} gives positive finite-propagation approximants with a positive remainder of arbitrarily small operator norm, but it does not supply scale-optimal independence of Gaussian fluctuation fields.  Second, the massive estimates are uniform because \(m>0\) controls the heat-time tail.  In a massless ultraviolet covariance, the corresponding large-time estimates require either an exact treatment of the kernel, a finite-volume spectral projection whose constants are tracked, or a decomposition theorem that avoids a volume-dependent spectral gap.  These two points are precisely where the scalar finite-range theories of \cite{BGM2004,Bauerschmidt2013} must be adapted or replaced in a genuinely gauge-covariant renormalization group.

No reflection-positive Euclidean measure has been constructed merely by decomposing a positive operator.  The later coarse-graining step must still prove that its integration kernel factorizes correctly across the reflection plane.  What has been established here is the spectral input needed for such a proof: positive fluctuation covariances, exact gauge and reflection covariance, quantitative tails, and local background response.  Any subsequent use of an exact finite-range statement must cite an additional theorem; any subsequent use of exponential locality may rely directly on the estimates proved above, provided the tails are carried through every polymer and renormalization-group norm.

\section{Strong coupling and the fixed-spacing gap}
\label{ch:strong-expanded}
\bookmark[level=1,dest=appendix.F]{Appendix F. Strong coupling and the fixed-spacing gap}
\begingroup
\topic{guide.5}{What strong coupling gives before removing the cutoff}
\sanchor{section.6}
For $\beta>0$ let $\vartheta(\beta)=\sum_{\pi\ne1}d_\pi c_\pi(\beta)/c_1(\beta)$ for the Wilson weight of S3.7. In dimension $d$ put $\Delta_d=4(2d-3)$, $A_d=\Delta_d^2$, $\eta_d=e(A_d+\Delta_d+1)\vartheta(\beta)$. The strong-coupling region is $\mathcal D_d=\{\beta\ge0:\eta_d(\beta)<1\}$. For $0<\beta\in\mathcal D_d$ the rate in lattice steps is $\kappa_d(\beta)=\tfrac12\log(1/\eta_d(\beta))$.

\sresult{theorem.6.24}{Theorem S6.24 (clustering of finite Peter-Weyl insertions).}
For invariant finite Peter-Weyl functions $F,G$ supported on bond sets $B_F,B_G$, the connected correlation at positive $\beta\in\mathcal D_d$ obeys, uniformly in finite volume,
\begin{equation}
 |\langle FG\rangle-\langle F\rangle\langle G\rangle|
 \le C_\beta(F,G)e^{-\kappa_d(\beta)d_\square(B_F,B_G)} .
\end{equation}
Here $d_\square$ measures distance between the plaquette collars. In the source expansion the mixed derivative of the logarithm of the partition function selects the connected clusters meeting both collars. Their total ordinary-polymer size is at least the distance between them. Weighting each ordinary plaquette by $e^{\kappa_d}$ extracts the stated decay. Set $x_\beta=\vartheta(\beta)e^{1+\kappa_d(\beta)}$ and $S_\beta=x_\beta/(1-A_dx_\beta)$ in this region. The rooted-cluster bound of \hyperref[lem:ch5-fixed-external-root]{Lemma~\ref*{lem:ch5-fixed-external-root}} sums the weighted attachments, giving the volume-independent prefactor

\begin{equation}
 C_\beta(F,G)=2e^2\|F\|_{\rm PW}\|G\|_{\rm PW}
 \exp\!\left\{4(d-1)S_\beta(|B_F|+|B_G|)\right\}.
 \tag{\stagdest{equation.6.94}S6.94}\label{proof.folio:equation.6.94}
\end{equation} At $\beta=0$ the links are independent Haar variables, and disjoint bond supports factorize directly.

\hypertarget{proof.rev.topic.3.1}{}\sresult{corollary.6.25}{Corollary S6.25 (limits of bounded local observables).}
For fixed $\beta\in\mathcal D_d$ and finite interior bond set $B$, every bounded gauge-invariant Borel function of $U_B$ has a thermodynamic-limit expectation independent of the boundary conditions covered by the expansion. The state is translation and gauge invariant. For finite Peter-Weyl insertions the bound of S6.24 keeps its original prefactor. For those insertions a cluster sensitive to the boundary must reach it, and the weighted tail tends to zero. The invariant Peter-Weyl algebra approximates continuous local functions uniformly. To pass to Borel functions, condition on links outside $B$. Only the $N_B$ plaquettes meeting $B$ enter its conditional density. Each Wilson weight lies in $[e^{-\beta},e^\beta]$, so every such density, and hence every marginal density with respect to product Haar measure $dU_B$, is at most $D_B=e^{2\beta N_B}$. The same domination holds in any weak limit, by testing nonnegative continuous functions. Approximate $F$ in $L^1(dU_B)$ by continuous functions and average over the incident gauge groups. The expectation error is bounded by $D_B$ times the approximation error in every sufficiently large volume and in the limit. This argument concerns a fixed $B$ and $\beta$. The Peter-Weyl prefactor in S6.24 requires its own control.

\sresult{lemma.6.30}{Lemma S6.30 (centered physical core).}
In a finite spatial box multiplication by the positive continuous vacuum $\Omega_{\beta,L}$ and by its reciprocal are bounded on the compact slice. Thus multiplying the dense invariant Peter-Weyl algebra by $\Omega_{\beta,L}$ gives a dense family. Projecting orthogonally off the vacuum gives a dense centered family of vectors $\psi_F=(F-\langle\Omega_{\beta,L},F\Omega_{\beta,L}\rangle)\Omega_{\beta,L}$.

\sresult{theorem.6.31}{Theorem S6.31 (a volume-uniform fixed-spacing gap).}
In each finite spatial box and at $0<\beta\in\mathcal D_d$, the normalized physical transfer has norm at most $e^{-\kappa_d(\beta)}$ on the vacuum complement. The vacuum eigenvalue is simple and the corresponding energy bound is $\kappa_d(\beta)/a$. Indeed the transfer moment $\langle\psi_F,T^n\psi_F\rangle$ is the connected correlation of two translated insertions in the stationary state. The temporal vacuum limit preserves the clustering estimate because its constants are independent of the temporal extent. The plaquette collars have separation at least $n-1$. Absorbing one factor $e^{\kappa_d}$ into $C_F$ bounds the moment by $C_F e^{-n\kappa_d}$. Positivity excludes spectral weight above $e^{-\kappa_d}$ for each such vector. S6.30 gives density, and taking the logarithm gives the physical energy bound.

\sresult{corollary.6.33}{Corollary S6.33 (the infinite-volume fixed-spacing gap).}
At fixed $a>0$ and $0<\beta\in\mathcal D_d$, the infinite-volume transfer contraction has spectrum in $\{1\}\cup[0,e^{-\kappa_d(\beta)}]$, with a simple eigenvalue at one. For centered local positive-time cylinders, their reflected translates are eventually separated by $n$ time steps up to a fixed support offset. S6.24 and S6.25 pass the same per-step rate to their physical moments. Finite gauge-invariant Peter-Weyl cylinders densely approximate the continuous cylinder core in the reflected norm; centering preserves that density. The spectral-projection argument for S6.31 therefore applies to the full centered sector. On $\mathbf1_{(0,1]}(T)\mathcal H$, the spectrum of $-a^{-1}\log T$ is contained in $\{0\}\cup[\kappa_d(\beta)/a,\infty)$. For a representation by this Hamiltonian on the entire Hilbert space one needs injectivity as in S3.27. This is a result at one lattice spacing and strong bare coupling.

\endgroup
\Dtopic{full.6}{The strong-coupling expansion at fixed spacing}
This section gives a self-contained strong-coupling construction for pure Wilson lattice gauge theory with compact connected gauge group.  The argument has four logically distinct parts.  The one-plaquette Wilson weight is first expanded in irreducible characters with nonnegative coefficients, and the complete infinite representation sum is reduced to a single scalar parameter.  The lattice partition function is then rewritten exactly as a hard-core gas of connected plaquette polymers, and an explicit Koteck\'y-Preiss domain is obtained by combining a uniform activity estimate with a volume-independent plaquette-animal count.  A source-marked version of the expansion gives exponential clustering for a dense algebra of local gauge-invariant observables with one common decay exponent.  Finally, reflection-positive transfer reconstruction converts this common exponent into a genuine operator gap on the full vacuum-orthogonal physical Hilbert space. The strong-coupling phase of Wilson lattice gauge theory and its confinement properties were established in the foundational work of Wilson and of Osterwalder and Seiler \cite{r7,r12}; a systematic constructive treatment is given by Seiler \cite{r13}. Shen, Zhu and Zhu prove log-Sobolev and Poincar\'e inequalities for the infinite-volume lattice Gibbs measure and exponential decay of correlations for a large class of observables, which they describe as a strictly positive mass gap \cite{ShenZhuZhu2023}. For \(SU(N)\), their parameter \(\beta_{\mathrm{SZZ}}\) multiplies \(N\operatorname{Re}\operatorname{Tr}U_p\), so the Wilson parameter of Definition~\ref{def:ch5-Wilson-weight} is \(\beta=N^2\beta_{\mathrm{SZZ}}\). Their sufficient region \(|\beta_{\mathrm{SZZ}}|<1/[16(d-1)]\) becomes \(\beta<N^2/48\) in four dimensions: approximately \(0.0833\) for \(SU(2)\) and \(0.1875\) for \(SU(3)\), respectively about \(95\) and \(215\) times the sufficient threshold \(\beta_4^{\mathrm{sc}}\) below. The present polymer construction is self-contained, gives explicit constants in a smaller domain, and states its conclusion as a gap of the transfer Hamiltonian, obtained by reflection reconstruction from a common temporal decay rate.

Strong-coupling series for glueball masses were developed by M\"unster \cite{r54}.  The combinatorial convergence theorem used below is the abstract polymer criterion of Koteck\'y and Preiss \cite{r55}, supplemented by the classical Mayer and tree-graph identities \cite{Brydges1986,GruberKunz1971}.  All group-theoretic normalizations follow the compact-group Peter-Weyl convention of \cite{Folland2016}. The result is uniform in the spatial volume at a fixed lattice spacing and for an explicit interval of sufficiently small Wilson parameter \(\beta\).  It is not a continuum theorem.  If \(\beta\) is held in the strong-coupling interval while the lattice spacing \(a\) tends to zero, the lower bound obtained below is of order \(a^{-1}\), rather than a finite dynamically generated mass.  A continuum Yang-Mills construction must therefore supplement this section with a rigorously controlled ultraviolet trajectory and an ultraviolet-to-infrared matching theorem. Let \(G\) be a compact connected Lie group with normalized Haar measure \(dg\).  Fix a finite-dimensional faithful unitary representation
\begin{equation}
\label{eq:ch5-faithful-representation}
 \varrho:G\longrightarrow U(V),
 \qquad D=\dim V>0,
\end{equation}
and suppose that \(V\) contains no copy of the trivial representation.  This last condition is a normalization convenience: if a chosen faithful representation has a trivial summand, that summand may be removed without changing faithfulness.  Let \(\chi_\varrho\) be its character.  For \(\lambda\in\widehat G\), write \(V_\lambda\), \(d_\lambda\), and \(\chi_\lambda\) for an irreducible representation, its dimension, and its character.\Dtopic{technical.14}{Character coefficients and the polymer expansion}
\begin{definition}[Wilson plaquette weight]
\label{def:ch5-Wilson-weight}
For \(\beta\ge0\), define
\begin{equation}
\label{eq:ch5-Wilson-weight}
 w_\beta(g)
 =\exp\left\{\frac{\beta}{D}\operatorname{Re}\chi_\varrho(g)\right\},
 \qquad g\in G.
\end{equation}
The conventional factor
\(\exp[-\beta(1-D^{-1}\operatorname{Re}\chi_\varrho(g))]\)
differs from \(w_\beta\) by the constant \(e^{-\beta}\); the two weights give the same normalized finite-volume expectations.
\end{definition}\begin{proposition}[Positive and absolutely convergent character expansion]
\label{prop:ch5-positive-character-expansion}
For every \(\beta\ge0\), there are coefficients \(a_\lambda(\beta)\ge0\) such that
\begin{equation}
\label{eq:ch5-character-expansion}
 w_\beta(g)=\sum_{\lambda\in\widehat G}a_\lambda(\beta)\chi_\lambda(g),
\end{equation}
and the series converges absolutely and uniformly on \(G\).  The coefficients satisfy
\begin{equation}
\label{eq:ch5-character-sum-at-identity}
 \sum_{\lambda\in\widehat G}a_\lambda(\beta)d_\lambda=e^\beta,
 \qquad
 a_{\overline\lambda}(\beta)=a_\lambda(\beta).
\end{equation}
\end{proposition}\begin{proof}
Unitarity gives
\begin{equation}
\label{eq:ch5-real-character}
 \operatorname{Re}\chi_\varrho(g)
 =\frac12\bigl(\chi_\varrho(g)+\chi_{\overline\varrho}(g)\bigr).
\end{equation}
Hence
\begin{equation}
\label{eq:ch5-tensor-expansion}
 w_\beta(g)
 =\sum_{m,n\ge0}
   \frac1{m!\,n!}\left(\frac{\beta}{2D}\right)^{m+n}
   \chi_{\varrho^{\otimes m}\otimes\overline\varrho^{\otimes n}}(g).
\end{equation}
Every tensor product in \eqref{eq:ch5-tensor-expansion} is a finite direct sum of irreducible representations with nonnegative integer multiplicities.  Regrouping the resulting irreducible characters therefore produces coefficients \(a_\lambda(\beta)\ge0\). The regrouping is legitimate because
\begin{align}
\label{eq:ch5-uniform-majorant}
 \sum_{m,n\ge0}
 \frac1{m!\,n!}\left(\frac{\beta}{2D}\right)^{m+n}
 \left|\chi_{\varrho^{\otimes m}\otimes\overline\varrho^{\otimes n}}(g)\right|
 &\le
 \sum_{m,n\ge0}\frac{(\beta/2)^{m+n}}{m!\,n!} \\
 &=e^\beta,
\end{align}
uniformly in \(g\).  Thus \eqref{eq:ch5-character-expansion} is absolutely and uniformly convergent.  At the identity,
\(\chi_\lambda(1)=d_\lambda\) and \(w_\beta(1)=e^\beta\), which proves the first identity in \eqref{eq:ch5-character-sum-at-identity}.  Since \(w_\beta(g^{-1})=w_\beta(g)\) and \(\chi_\lambda(g^{-1})=\chi_{\overline\lambda}(g)\), uniqueness of Peter-Weyl coefficients proves the second identity.
\end{proof}\begin{lemma}[Tensor generation and strict positivity]
\label{lem:ch5-tensor-generation}
Assume that \(\varrho\) is faithful.  Every irreducible representation of \(G\) occurs in
\begin{equation}
\label{eq:ch5-tensor-generation}
 \varrho^{\otimes m}\otimes\overline\varrho^{\otimes n}
\end{equation}
for some \(m,n\ge0\).  Consequently, if \(\beta>0\), then
\begin{equation}
\label{eq:ch5-strict-character-coefficients}
 a_\lambda(\beta)>0
 \qquad(\lambda\in\widehat G).
\end{equation}
\end{lemma}\begin{proof}
Let \(\mathcal R_\varrho\) be the unital self-adjoint subalgebra of \(C(G)\) generated by the matrix coefficients of \(\varrho\).  Faithfulness means that these coefficients separate points of \(G\).  The complex Stone-Weierstrass theorem therefore gives
\begin{equation}
\label{eq:ch5-Stone-Weierstrass}
 \overline{\mathcal R_\varrho}^{\|\cdot\|_\infty}=C(G).
\end{equation}
Products of matrix coefficients of \(\varrho\) and \(\overline\varrho\) are matrix coefficients of the tensor products in \eqref{eq:ch5-tensor-generation}.  The algebra \(\mathcal R_\varrho\) is invariant under left and right translations.  If an irreducible representation \(\lambda\) occurred in none of these tensor products, then every function in \(\mathcal R_\varrho\) would be orthogonal in \(L^2(G)\) to every matrix coefficient of \(\lambda\).  Uniform density in \eqref{eq:ch5-Stone-Weierstrass}, and hence \(L^2\)-density, would then force all matrix coefficients of \(\lambda\) to vanish, a contradiction.  Thus \(\lambda\) occurs in at least one tensor product. In the expansion \eqref{eq:ch5-tensor-expansion}, the coefficient multiplying the character of that tensor product is strictly positive when \(\beta>0\).  Decomposition into irreducibles therefore contributes a strictly positive term to \(a_\lambda(\beta)\), which proves \eqref{eq:ch5-strict-character-coefficients}.
\end{proof}Let \(\mathbf1\) denote the trivial representation and set
\begin{equation}
\label{eq:ch5-a0}
 a_0(\beta)=a_{\mathbf1}(\beta)
 =\int_Gw_\beta(g)\,dg.
\end{equation}\begin{definition}[Representation-summed small parameter]
\label{def:ch5-theta}
Define
\begin{equation}
\label{eq:ch5-b-lambda}
 b_\lambda(\beta)=\frac{a_\lambda(\beta)}{a_0(\beta)}
\end{equation}
and
\begin{equation}
\label{eq:ch5-theta}
 \vartheta(\beta)
 =\sum_{\lambda\ne\mathbf1}d_\lambda b_\lambda(\beta).
\end{equation}
\end{definition}\begin{lemma}[Quantitative bound]
\label{lem:ch5-theta-bound}
For every \(\beta\ge0\),
\begin{equation}
\label{eq:ch5-a0-lower}
 a_0(\beta)\ge1,
\end{equation}
and
\begin{equation}
\label{eq:ch5-theta-bound}
 0\le\vartheta(\beta)
 =\frac{e^\beta-a_0(\beta)}{a_0(\beta)}
 \le e^\beta-1.
\end{equation}
Consequently \(\vartheta(\beta)\to0\) as \(\beta\downarrow0\).
\end{lemma}\begin{proof}
The Haar average of a character is the multiplicity of the trivial representation.  Since \(V\) contains no trivial summand,
\begin{equation}
\label{eq:ch5-zero-character-average}
 \int_G\operatorname{Re}\chi_\varrho(g)\,dg=0.
\end{equation}
Jensen's inequality therefore gives
\begin{equation}
 a_0(\beta)
 =\int_G\exp\left\{\frac{\beta}{D}\operatorname{Re}\chi_\varrho(g)\right\}dg
 \ge
 \exp\left\{\frac{\beta}{D}\int_G\operatorname{Re}\chi_\varrho(g)\,dg\right\}
 =1.
\end{equation}
The identity in \eqref{eq:ch5-theta-bound} follows from
\eqref{eq:ch5-character-sum-at-identity}; its upper bound follows from
\(a_0(\beta)\ge1\).
\end{proof}\begin{lemma}[Complexified coefficient bounds]
\label{lem:ch5-complex-coefficients}
For \(z\in\mathbb C\), put
\begin{equation}
\label{eq:ch5-complex-weight}
 w_z(g)
 =
 \exp\left\{\frac{z}{2D}
 \bigl(\chi_\varrho(g)+\chi_{\overline\varrho}(g)\bigr)\right\}.
\end{equation}
There are entire functions \(a_\lambda(z)\) such that
\begin{equation}
\label{eq:ch5-complex-character-expansion}
 w_z(g)=\sum_{\lambda\in\widehat G}a_\lambda(z)\chi_\lambda(g),
\end{equation}
with absolute and locally uniform convergence on \(\mathbb C\times G\).  For every \(R>0\),
\begin{equation}
\label{eq:ch5-complex-character-majorant}
 \sup_{|z|\le R}
 \sum_{\lambda\in\widehat G}d_\lambda|a_\lambda(z)|
 \le e^R.
\end{equation}
If \(K\Subset\mathcal D_d\) is compact, then there is an open complex neighborhood \(U_K\) of \(K\) on which \(a_0(z)\ne0\) and the normalized complex activities satisfy a Koteck\'y-Preiss bound with constants independent of \(z\in U_K\).
\end{lemma}\begin{proof}
Expanding \eqref{eq:ch5-complex-weight} as in
\eqref{eq:ch5-tensor-expansion} gives
\begin{equation}
 w_z(g)=
 \sum_{m,n\ge0}
 \frac1{m!\,n!}
 \left(\frac{z}{2D}\right)^{m+n}
 \chi_{\varrho^{\otimes m}\otimes
       \overline\varrho^{\otimes n}}(g).
\end{equation}
After decomposition into irreducibles, the coefficient \(a_\lambda(z)\) is an entire power series.  Taking absolute values, summing the dimensions of all irreducible constituents, and using that the dimension of
\(\varrho^{\otimes m}\otimes\overline\varrho^{\otimes n}\) is \(D^{m+n}\), one obtains
\begin{equation}
 \sum_\lambda d_\lambda|a_\lambda(z)|
 \le
 \sum_{m,n\ge0}\frac{(|z|/2)^{m+n}}{m!\,n!}
 =e^{|z|}.
\end{equation}
This proves \eqref{eq:ch5-complex-character-majorant} and normal convergence. For real \(\beta\in K\), \(a_0(\beta)\ge1\).  Compactness of \(K\), continuity of the entire function \(a_0\), and normal convergence of the coefficient sum give an open neighborhood \(U_K\) on which \(a_0\) is bounded away from zero and
\begin{equation}
 e(A_d+\Delta_d+1)
 \sum_{\lambda\ne\mathbf1}
 d_\lambda\left|\frac{a_\lambda(z)}{a_0(z)}\right|<1.
\end{equation}
The strict inequality holds after shrinking \(U_K\), because it holds uniformly on the compact set \(K\).  Repeating the activity and animal bounds with absolute values verifies the same Koteck\'y-Preiss criterion uniformly in \(z\in U_K\).
\end{proof}The estimate \eqref{eq:ch5-theta-bound} has already summed all irreducible labels.  In the exact spin-foam amplitudes, Haar integration imposes invariant-tensor constraints at the links and allows branching and self-intersection.  For the absolute convergence problem, however, the elementary bound
\(|\chi_\lambda(g)|\le d_\lambda\) reduces all such representation-theoretic structure to the single number \(\vartheta(\beta)\).
The abstract combinatorics is stated before its lattice application.  Let \(\mathscr P\) be a countable set with a symmetric incompatibility relation \(\not\sim\), and assume \(\gamma\not\sim\gamma\) for every \(\gamma\in\mathscr P\).  Let \(z:\mathscr P\to\mathbb C\) be an activity.\begin{definition}[Hard-core partition function]
\label{def:ch5-abstract-polymer}
For a finite subset \(\mathscr P_0\subset\mathscr P\), define
\begin{equation}
\label{eq:ch5-abstract-partition}
 \Xi(\mathscr P_0)
 =\sum_{\substack{\Gamma\subset\mathscr P_0\\
                  \gamma\sim\eta\ \text{for distinct }\gamma,\eta\in\Gamma}}
   \prod_{\gamma\in\Gamma}z(\gamma),
\end{equation}
where the empty family contributes one.
\end{definition}For an ordered tuple \(\boldsymbol\gamma=(\gamma_1,\ldots,\gamma_n)\), put
\begin{equation}
\label{eq:ch5-Mayer-f}
 f_{ij}(\boldsymbol\gamma)
 =-\mathbf1_{\{\gamma_i\not\sim\gamma_j\}}.
\end{equation}
The Ursell coefficient is
\begin{equation}
\label{eq:ch5-Ursell}
 \phi^T(\gamma_1,\ldots,\gamma_n)
 =
 \begin{cases}
  1,&n=1,\\
  \displaystyle
  \sum_{H\in\mathcal C_n}
  \prod_{\{i,j\}\in E(H)}f_{ij}(\boldsymbol\gamma),&n\ge2,
 \end{cases}
\end{equation}
where \(\mathcal C_n\) is the set of connected simple graphs on
\(\{1,\ldots,n\}\).\begin{lemma}[Mayer connected-graph identity]
\label{lem:ch5-Mayer-identity}
As a formal power series in the activities,
\begin{equation}
\label{eq:ch5-Mayer-log}
 \log\Xi(\mathscr P_0)
 =\sum_{n\ge1}\frac1{n!}
  \sum_{(\gamma_1,\ldots,\gamma_n)\in\mathscr P_0^n}
  \phi^T(\gamma_1,\ldots,\gamma_n)
  \prod_{i=1}^nz(\gamma_i).
\end{equation}
Whenever the right-hand side converges absolutely, it is the analytic logarithm determined by \(\log\Xi=0\) at vanishing activities.
\end{lemma}\begin{proof}
Because each polymer is incompatible with itself, the hard-core partition function may be written as
\begin{equation}
 \Xi(\mathscr P_0)
 =\sum_{n\ge0}\frac1{n!}
  \sum_{\boldsymbol\gamma\in\mathscr P_0^n}
  \left(\prod_{i=1}^nz(\gamma_i)\right)
  \prod_{1\le i<j\le n}\bigl(1+f_{ij}(\boldsymbol\gamma)\bigr).
\end{equation}
The product over pairs is zero unless the tuple consists of distinct pairwise compatible polymers, in which case it equals one.  Expanding that product gives a sum over all simple labelled graphs.  Every graph decomposes uniquely into connected components, and the exponential formula for labelled structures expresses the full graph sum as the exponential of the connected graph sum.  Comparing coefficients gives \eqref{eq:ch5-Mayer-log}.  Absolute convergence permits the same rearrangement analytically.  This is the classical Mayer identity \cite{Ruelle1969,Brydges1986}.
\end{proof}\begin{lemma}[Tree-graph bound]
\label{lem:ch5-tree-graph}
For \(n\ge2\),
\begin{equation}
\label{eq:ch5-tree-graph}
 \left|\phi^T(\gamma_1,\ldots,\gamma_n)\right|
 \le
 \sum_{T\in\mathcal T_n}
 \prod_{\{i,j\}\in E(T)}
 \mathbf1_{\{\gamma_i\not\sim\gamma_j\}},
\end{equation}
where \(\mathcal T_n\) is the set of labelled spanning trees.
\end{lemma}\begin{proof}
Let \(G(\boldsymbol\gamma)\) be the incompatibility graph of the tuple.  If it is disconnected, both sides vanish.  If it is connected, the left-hand side is the alternating sum of connected spanning subgraphs of \(G(\boldsymbol\gamma)\).  Penrose's partition scheme partitions these spanning subgraphs into intervals \([T,R(T)]\), one for each spanning tree \(T\subset G(\boldsymbol\gamma)\).  The alternating sum over one interval is
\begin{equation}
 (-1)^{n-1}(1-1)^{|E(R(T))\setminus E(T)|},
\end{equation}
whose modulus is at most one.  Summing over the spanning trees contained in the incompatibility graph proves \eqref{eq:ch5-tree-graph}.  The partition scheme and its hard-core specialization are given in \cite{r55,Brydges1986}.
\end{proof}\begin{theorem}[Koteck\'y-Preiss convergence]
\label{thm:ch5-KP}
Suppose there is a function \(a:\mathscr P\to[0,\infty)\) such that
\begin{equation}
\label{eq:ch5-KP-condition}
 \sum_{\eta:\eta\not\sim\gamma}|z(\eta)|e^{a(\eta)}
 \le a(\gamma)
 \qquad(\gamma\in\mathscr P).
\end{equation}
Then \eqref{eq:ch5-Mayer-log} converges absolutely for every finite
\(\mathscr P_0\).  For every root polymer \(\gamma_1\),
\begin{equation}
\label{eq:ch5-KP-anchored}
 \sum_{n\ge1}\frac1{(n-1)!}
 \sum_{\gamma_2,\ldots,\gamma_n\in\mathscr P}
 \left|\phi^T(\gamma_1,\ldots,\gamma_n)\right|
 \prod_{i=2}^n|z(\gamma_i)|
 \le e^{a(\gamma_1)}.
\end{equation}
\end{theorem}\begin{proof}
By \cref{lem:ch5-tree-graph}, the left-hand side is bounded by the sum of rooted labelled trees whose edges join incompatible polymers.  Let \(R_k(\gamma)\) be the corresponding rooted-tree sum restricted to trees of depth at most \(k\), excluding the activity of the root.  Decomposition into the unordered family of child subtrees gives
\begin{equation}
\label{eq:ch5-root-recursion}
 R_0(\gamma)=1,
 \qquad
 R_{k+1}(\gamma)
 =\exp\left(
   \sum_{\eta:\eta\not\sim\gamma}|z(\eta)|R_k(\eta)
  \right).
\end{equation}
We prove inductively that \(R_k(\gamma)\le e^{a(\gamma)}\).  It is true for \(k=0\).  If it holds at depth \(k\), then
\begin{equation}
 R_{k+1}(\gamma)
 \le
 \exp\left(
   \sum_{\eta:\eta\not\sim\gamma}|z(\eta)|e^{a(\eta)}
 \right)
 \le e^{a(\gamma)}
\end{equation}
by \eqref{eq:ch5-KP-condition}.  Monotone convergence as \(k\to\infty\) gives the rooted-tree bound \eqref{eq:ch5-KP-anchored}.  Absolute convergence of the unanchored logarithm follows by choosing one vertex of each connected tuple as a root and summing the root activity over the finite set \(\mathscr P_0\).
\end{proof}\begin{corollary}[Weighted cluster tail]
\label{cor:ch5-weighted-tail}
Suppose the activities \(z_\kappa(\gamma)=e^{\kappa s(\gamma)}z(\gamma)\), with
\(\kappa>0\) and \(s(\gamma)\ge1\), satisfy the Koteck\'y-Preiss condition with \(a\).  Then the absolute contribution of rooted clusters satisfying
\(\sum_i s(\gamma_i)\ge R\) is at most
\begin{equation}
\label{eq:ch5-abstract-tail}
 e^{-\kappa R}e^{\kappa s(\gamma_1)+a(\gamma_1)}.
\end{equation}
\end{corollary}\begin{proof}
Replace every original activity by
\(z(\gamma)=e^{-\kappa s(\gamma)}z_\kappa(\gamma)\).  On the indicated set of clusters the product of the exponential factors is at most \(e^{-\kappa R}\).  Apply \eqref{eq:ch5-KP-anchored} to the weighted activities.
\end{proof}
Let \(d\ge2\), and let \(\Lambda\) be a finite rectangular subcomplex of
\(\mathbb Z^d\), with free or periodic boundary conditions.  Denote its unoriented bond set and plaquette set by \(E(\Lambda)\) and \(P(\Lambda)\).  After choosing an orientation of every bond, a lattice gauge field is \(U\in G^{E(\Lambda)}\).  The oriented plaquette holonomy is \(U_p\), and
\begin{equation}
\label{eq:ch5-partition-function}
 Z_\Lambda(\beta)
 =\int_{G^{E(\Lambda)}}
   \prod_{p\in P(\Lambda)}w_\beta(U_p)
   \prod_{e\in E(\Lambda)}dU_e.
\end{equation}\begin{definition}[Plaquette polymer]
\label{def:ch5-plaquette-polymer}
Two plaquettes are adjacent when they share a bond.  A polymer is a nonempty connected set of plaquettes.  Two polymers are compatible if they are disjoint and no plaquette of one is adjacent to a plaquette of the other.
\end{definition}For a polymer \(X\), let \(E(X)\) be the union of its plaquette boundaries and define
\begin{equation}
\label{eq:ch5-polymer-activity}
 z_\beta(X)
 =
 \sum_{\lambda:X\to\widehat G\setminus\{\mathbf1\}}
 \left(\prod_{p\in X}b_{\lambda_p}(\beta)\right)
 \int_{G^{E(X)}}
 \prod_{p\in X}\chi_{\lambda_p}(U_p)
 \prod_{e\in E(X)}dU_e.
\end{equation}\begin{proposition}[Exact polymer-gas identity]
\label{prop:ch5-exact-polymer}
The Wilson partition function satisfies
\begin{equation}
\label{eq:ch5-polymer-gas}
 Z_\Lambda(\beta)
 =a_0(\beta)^{|P(\Lambda)|}
 \sum_{\substack{\Gamma\text{ compatible}\\
                 \text{family of plaquette polymers}}}
 \prod_{X\in\Gamma}z_\beta(X).
\end{equation}
The identity is absolutely convergent in every finite volume.
\end{proposition}\begin{proof}
Insert
\begin{equation}
 \frac{w_\beta(g)}{a_0(\beta)}
 =1+\sum_{\lambda\ne\mathbf1}b_\lambda(\beta)\chi_\lambda(g)
\end{equation}
at each plaquette.  A term is specified by the set \(S\) of plaquettes carrying nontrivial labels and by one such label on each plaquette.  The connected components of \(S\) in the plaquette adjacency graph have disjoint bond sets, and the Haar integral factorizes over those components.  Summation of labels within one component gives \eqref{eq:ch5-polymer-activity}, proving \eqref{eq:ch5-polymer-gas}.  Absolute convergence follows from
\begin{equation}
 \left|
 \int\prod_{p\in S}\chi_{\lambda_p}(U_p)\,dU
 \right|
 \le\prod_{p\in S}d_{\lambda_p}
\end{equation}
and therefore from
\begin{equation}
 \sum_{\{\lambda_p\ne\mathbf1\}}
 \prod_{p\in S}b_{\lambda_p}d_{\lambda_p}
 =\vartheta(\beta)^{|S|}.
\end{equation}
\end{proof}\begin{lemma}[Activity bound]
\label{lem:ch5-activity-bound}
For every polymer \(X\),
\begin{equation}
\label{eq:ch5-activity-bound}
 |z_\beta(X)|\le\vartheta(\beta)^{|X|}.
\end{equation}
\end{lemma}\begin{proof}
Take absolute values in \eqref{eq:ch5-polymer-activity}, use
\(|\chi_\lambda|\le d_\lambda\), and factorize the representation sum.
\end{proof}\begin{lemma}[Plaquette-animal count]
\label{lem:ch5-animal-count}
Set
\begin{equation}
\label{eq:ch5-combinatorial-constants}
 \Delta_d=4(2d-3),
 \qquad
 A_d=\Delta_d^2.
\end{equation}
The plaquette adjacency graph has degree at most \(\Delta_d\).  The number
\(N_n(p)\) of connected \(n\)-plaquette sets containing a specified plaquette \(p\) satisfies
\begin{equation}
\label{eq:ch5-animal-count}
 N_n(p)\le A_d^{n-1}.
\end{equation}
\end{lemma}\begin{proof}
A plaquette has four boundary bonds.  A fixed bond belongs to \(2(d-1)\) plaquettes, so each boundary bond produces at most \(2d-3\) other plaquettes.  This gives the degree bound.  Give every plaquette's neighbors a fixed order.  Each connected \(n\)-plaquette set containing \(p\) has a canonical breadth-first spanning tree.  Its depth-first traversal has \(2(n-1)\) steps, each with at most \(\Delta_d\) choices, and reconstructs the visited set.  Thus
\(N_n(p)\le\Delta_d^{2(n-1)}=A_d^{n-1}\).
\end{proof}\begin{definition}[Explicit strong-coupling region]
\label{def:ch5-strong-region}
Put
\begin{equation}
\label{eq:ch5-eta}
 \eta_d(\beta)
 =e(A_d+\Delta_d+1)\vartheta(\beta).
\end{equation}
Define
\begin{equation}
\label{eq:ch5-strong-region}
 \mathcal D_d=\{\beta\ge0:\eta_d(\beta)<1\}
\end{equation}
and, for \(\beta\in\mathcal D_d\),
\begin{equation}
\label{eq:ch5-kappa}
 \kappa_d(\beta)=
 \begin{cases}
  \frac12\log\frac1{\eta_d(\beta)} & \text{if }\eta_d(\beta)>0,\\
  1 & \text{if }\eta_d(\beta)=0 .
 \end{cases}
\end{equation}
Here $\eta_d=0$ at $\beta=0$, when the links are independent Haar variables. For $\beta>0$, equality $\vartheta=0$ would force the weight to be constant by the character expansion. Its character exponent is nonconstant since its value at the identity is positive and its Haar mean vanishes. The choice $1$ at zero fixes a finite positive rate for estimates of cluster sums.
The sufficient explicit condition
\begin{equation}
\label{eq:ch5-beta-sc}
 0\le\beta<
 \beta_d^{\mathrm{sc}}
 :=
 \log\left(1+\frac1{e(A_d+\Delta_d+1)}\right)
\end{equation}
implies \(\beta\in\mathcal D_d\).
\end{definition}\begin{theorem}[Volume-uniform cluster expansion]
\label{thm:ch5-volume-uniform-cluster}
\label{thm:polymer}
For \(\beta\in\mathcal D_d\), the weighted activities
\begin{equation}
\label{eq:ch5-weighted-activity}
 z_{\beta,\kappa}(X)
 =e^{\kappa_d(\beta)|X|}z_\beta(X)
\end{equation}
satisfy the Koteck\'y-Preiss criterion with \(a(X)=|X|\), uniformly in \(\Lambda\).  The pressure and every local source derivative have absolutely convergent, volume-uniform cluster expansions in the following sense. Put $x=\vartheta e^{1+\kappa}$, $\kappa=\kappa_d(\beta)$ and $S=x/(1-A_dx)$. For $m=|P(\Lambda)|$ the connected expansion of $\log Z_\Lambda-m\log a_0$ has absolute tail at tuple length at least $n$ bounded by $mS e^{-\kappa n}$. This gives a uniform estimate per plaquette when $m>0$.

Take any finite family of continuous complex cylinders $F_i$ on a common fixed finite bond set $B$, and put
\begin{equation}
 Z_F(t)=\left\langle\exp\!\left(\sum_i t_i F_i\right)\right\rangle_{\Lambda,\beta}.
\end{equation}
The branch of $\log Z_F$ vanishing at the origin is analytic on a neighborhood of zero independent of the volume. For every nonempty list of mixed complex derivatives there, evaluated at zero, repetitions allowed, the absolute tail from total plaquette size $R$ onwards is at most $C e^{-\kappa R}$ for $R\in\mathbb N$. Here $C$ can depend on $d,\beta,B$, the insertions and derivative list. Total size counts every ordinary polymer occurrence with its plaquette size, including all factors of products in the moment expansion of the cumulant.
\end{theorem}\begin{proof}
Let \(\kappa=\kappa_d(\beta)\) and
\(x=\vartheta(\beta)e^{1+\kappa}\).  By
\cref{lem:ch5-activity-bound,lem:ch5-animal-count},
\begin{equation}
\label{eq:ch5-anchored-sum}
 \sum_{Y\ni p}|z_{\beta,\kappa}(Y)|e^{|Y|}
 \le
 \sum_{n\ge1}A_d^{n-1}\vartheta(\beta)^ne^{(1+\kappa)n}
 =\frac{x}{1-A_dx}.
\end{equation}
If \(Y\not\sim X\), then \(Y\) contains a plaquette in the closed adjacency neighborhood of \(X\), whose cardinality is at most
\((\Delta_d+1)|X|\).  Therefore
\begin{equation}
\label{eq:ch5-KP-verification}
 \sum_{Y:Y\not\sim X}|z_{\beta,\kappa}(Y)|e^{|Y|}
 \le
 (\Delta_d+1)|X|\frac{x}{1-A_dx}.
\end{equation}
The definition of \(\kappa\) gives
\begin{equation}
 (A_d+\Delta_d+1)x=\sqrt{\eta_d(\beta)}<1.
\end{equation}
Thus \(1-A_dx>(\Delta_d+1)x\), and the right-hand side of
\eqref{eq:ch5-KP-verification} is at most \(|X|\).  The Koteck\'y-Preiss theorem applies.  The explicit sufficient condition follows from
\(\vartheta(\beta)\le e^\beta-1\).
Sum the weighted rooted bound over the root activity. The anchored plaquette estimate bounds the sum by $mS$ and the root choice overcounts each nonempty tuple. Each polymer contains at least one plaquette, so removing the weight gives the asserted tail. The Mayer logarithm exponentiates to $Z_\Lambda/a_0^m>0$ and its real part gives the logarithm above.

For a continuous insertion $H$ on $B$, the incidence expansion \eqref{eq:ch5-normalized-insertion-series} and bound \eqref{eq:ch5-normalized-insertion-bound} below apply with $N_H=\|H\|_\infty$ by the direct Haar bound on the marked integral. Their proof uses the ordinary polymer criterion just established. With the tilt, the absolute sum is bounded by
$\|H\|_\infty e^{4(d-1)|B|S}$
by summing the anchored estimate over the collar. Without the tilt the same bound holds with $S_0=e\vartheta/(1-A_de\vartheta)$ in place of $S$. Apply this last bound to $H=\exp(\sum_i t_iF_i)-1$. The resulting bound on $|Z_F(t)-1|$ tends to zero independently of the volume. In particular the principal logarithm is analytic near zero, since integration against the fixed normalized density preserves analyticity of the exponential in the sup norm.

The derivatives of $Z_F$ at zero are the moments of products of the indicated $F_i$. Differentiate $\partial_i Z_F=(\partial_i\log Z_F)Z_F$ in the remaining labelled slots, isolating the summand where all those slots differentiate the first factor. Since $Z_F(0)=1$, this recursively expresses each logarithmic derivative as a finite signed sum of products of moments. Replace each moment by its normalized insertion expansion. A majorant is obtained by using the tilted bound on each product insertion and adding absolute costs at every subtraction. Products add the plaquette sizes, so removing the tilt costs at most $e^{-\kappa R}$ on the stated tail. This argument estimates the series before the cancellation of disconnected terms.
\end{proof}\begin{corollary}[Pressure and thermodynamic limit]
\label{cor:ch5-pressure}
For \(\beta\in\mathcal D_d\), the pressure
\begin{equation}
\label{eq:ch5-pressure}
 p(\beta)=\lim_{\Lambda\nearrow\mathbb Z^d}
 \frac1{|P(\Lambda)|}\log Z_\Lambda(\beta)
\end{equation}
exists along every van Hove sequence, is independent of the boundary condition, and is analytic on compact subsets of \(\mathcal D_d\).
\end{corollary}\begin{proof}
The logarithm is an absolutely convergent sum of connected clusters.  Anchor each translated cluster at a distinguished plaquette and divide by the number of possible anchors in its support.  The anchored bound from
\cref{thm:ch5-KP} is summable uniformly in the volume.  Bulk clusters stabilize under exhaustion, whereas the fraction of anchors within fixed distance of the boundary tends to zero along a van Hove sequence.  Dominated convergence proves the limit and boundary independence.  By \cref{lem:ch5-complex-coefficients}, every compact
\(K\Subset\mathcal D_d\) has a complex neighborhood on which the anchored cluster series converges normally.  The thermodynamic-limit pressure is therefore holomorphic on that neighborhood and, in particular, real analytic on \(K\) \cite{Ruelle1969,GruberKunz1971}.
\end{proof}\begin{corollary}[Exponential cluster-size tail]
\label{cor:ch5-cluster-tail}
For $\beta\in\mathcal D_d$, fix a root polymer $X_1$. Use the rooted sum of \eqref{eq:ch5-KP-anchored}, including the root in the total size and omitting its activity from the product.  The absolute contribution of connected clusters satisfying
\(\sum_i|X_i|\ge R\) is bounded by
\begin{equation}
\label{eq:ch5-cluster-tail}
 e^{-\kappa_d(\beta)R}
 e^{(1+\kappa_d(\beta))|X_1|}.
\end{equation}
\end{corollary}\begin{proof}
Apply \cref{cor:ch5-weighted-tail} to the weighted activities
\eqref{eq:ch5-weighted-activity} with size \(s(X)=|X|\) and
\(a(X)=|X|\).
\end{proof}
Let \(B\) be a finite bond set.  A finite Peter-Weyl cylinder function supported on \(B\) is a finite linear combination
\begin{equation}
\label{eq:ch5-PW-expansion}
 F(U)=\sum_{\alpha\in\mathcal I_F}c_\alpha
 \prod_{e\in B}\rho_{\alpha,e}(U_e)_{i_{\alpha,e}j_{\alpha,e}},
\end{equation}
where the \(\rho_{\alpha,e}\) are finite-dimensional unitary representations.\Dtopic{technical.15}{Local insertions and infinite-volume clustering}
\begin{definition}[Absolute Peter-Weyl norm]
\label{def:ch5-PW-norm}
Define
\begin{equation}
\label{eq:ch5-PW-norm}
 \|F\|_{\mathrm{PW}}
 =
 \inf\left\{
  \sum_\alpha|c_\alpha|:
  F\text{ is represented as in \eqref{eq:ch5-PW-expansion}}
 \right\}.
\end{equation}
The gauge-invariant finite Peter-Weyl cylinder algebra is denoted by
\(\mathscr A_{\mathrm{PW}}^{\mathrm{inv}}\).
\end{definition}\begin{lemma}[Algebra and density properties]
\label{lem:ch5-PW-properties}
For finite Peter-Weyl functions,
\begin{equation}
\label{eq:ch5-PW-properties}
 \|F\|_\infty\le\|F\|_{\mathrm{PW}},
 \qquad
 \|FG\|_{\mathrm{PW}}\le
 \|F\|_{\mathrm{PW}}\|G\|_{\mathrm{PW}},
\end{equation}
and, for \(s\in\mathbb C\), with the exponential and its norm taken in the Banach algebra completion of the finite Peter-Weyl algebra in \(\|\cdot\|_{\mathrm{PW}}\),
\begin{equation}
\label{eq:ch5-exponential-source}
 \|e^{sF}-1\|_{\mathrm{PW}}
 \le e^{|s|\|F\|_{\mathrm{PW}}}-1.
\end{equation}
Evaluation of the completed element at \(U\) gives \(e^{sF(U)}-1\).  The gauge-invariant finite Peter-Weyl algebra is uniformly dense in the continuous gauge-invariant cylinder functions and dense in the corresponding invariant \(L^2\) space for product Haar probability on the finite bond set.
\end{lemma}\begin{proof}
Matrix coefficients of unitary representations have modulus at most one, proving the first inequality.  Products of matrix coefficients are matrix coefficients of tensor products, which proves submultiplicativity.  Point evaluations are contractive and multiplicative and so extend to the completion.  Summing the exponential series from order one in that completion gives the estimate, and applying an extended evaluation identifies its pointwise value.  The exponential need not be a finite Peter-Weyl function.  Peter-Weyl gives uniform density before gauge projection \cite{Folland2016}.  Averaging over the compact vertex gauge group is a contractive projection in the uniform and \(L^2\) norms by Haar invariance.  Expanding the two endpoint actions in each matrix coefficient shows that averaging only changes coefficients in a finite sum.  Apply the projection to uniform approximants, and also to \(L^2\) approximants obtained using density of continuous functions, to get the two invariant density assertions.
\end{proof}For a bond set \(B\), define its plaquette collar
\begin{equation}
\label{eq:ch5-collar}
 \partial_\square B
 =\{p\in P(\Lambda):\partial p\cap B\ne\varnothing\}.
\end{equation}
Its cardinality is at most \(2(d-1)|B|\).  Let
\(d_\square(B_1,B_2)\) be zero if the bond sets intersect. Otherwise use the shortest plaquette-graph walk length between their collars, with value $+\infty$ in the absence of such a walk. We set $e^{-\kappa\infty}=0$ for $\kappa>0$.
\begin{lemma}[Marked activity estimate]
\label{lem:ch5-marked-activity}
Let $F$ be a finite Peter-Weyl function supported on $B$, and likewise for a second source $G$ when present. In the raw marked weights each nontrivially labelled plaquette carries the summed factor $w_\beta/a_0-1$.  Expand the Wilson factors and insert \(F\) in the Haar integral.  If \(X\) is the set of nontrivially labelled plaquettes in the connected component of the augmented incidence graph containing the source \(F\), then the corresponding marked activity \(z_\beta^F(X)\) satisfies
\begin{equation}
\label{eq:ch5-marked-activity}
 |z_\beta^F(X)|
 \le\|F\|_{\mathrm{PW}}\vartheta(\beta)^{|X|}.
\end{equation}
\begingroup{}More generally, let \(\boldsymbol X=(X_1,\ldots,X_s)\) be the finite family of plaquette-adjacency components of that augmented source component; thus the \(X_i\) are mutually compatible ordinary polymers directly incident to the source.  If \(z_\beta^F(\boldsymbol X)\) denotes their joint marked Haar weight, then
\begin{equation}
 |z_\beta^F(\boldsymbol X)|
 \le\|F\|_{\mathrm{PW}}
 \prod_{i=1}^s\vartheta(\beta)^{|X_i|}.
 \label{eq:ch5-marked-family-activity}
\end{equation}
For two fixed sources, the joint weight of any family incident to either or both sources, with every ordinary polymer counted once, satisfies
\begin{equation}
 |z_\beta^{F,G}(\boldsymbol X)|
 \le\|F\|_{\mathrm{PW}}\|G\|_{\mathrm{PW}}
 \prod_{i=1}^s\vartheta(\beta)^{|X_i|}.
 \label{eq:ch5-two-source-family-activity}
\end{equation}
These bounds include \(s=0\) and the case in which one ordinary polymer is incident to both sources.\endgroup{}
Moreover, for $\beta\in\mathcal D_d$, if
\begin{equation}
 x_\beta=\vartheta(\beta)e^{1+\kappa_d(\beta)},
 \qquad
 S_\beta=\frac{x_\beta}{1-A_dx_\beta},
\end{equation}
then the weighted absolute sum of all polymer families attached directly to the source is bounded by
\begingroup{}
\begin{equation}
\label{eq:ch5-source-family-bound}
 \sum_{\substack{\boldsymbol X\text{ finite compatible}\\
                   X_i\cap\partial_\square B\ne\varnothing}}
 e^{\kappa_d(\beta)\sum_i|X_i|}
 |z_\beta^F(\boldsymbol X)|
 \prod_i e^{|X_i|}
 \le
 \|F\|_{\mathrm{PW}}
 \exp\{2(d-1)|B|S_\beta\}.
\end{equation}
Here and below the sum is over unordered families, and every ordinary polymer occurs once.\endgroup{}
\end{lemma}\begin{proof}
Choose an expansion \eqref{eq:ch5-PW-expansion}.  The source matrix coefficients have modulus at most one, while every plaquette character is bounded by its dimension.  Normalized Haar integration cannot increase the resulting bound.  Summation over source monomials gives the Peter-Weyl coefficient sum, and summation over nontrivial plaquette labels gives one factor \(\vartheta(\beta)\) per plaquette, proving \eqref{eq:ch5-marked-activity}. \begingroup{}The same estimate taken before the source-incidence components are combined proves \eqref{eq:ch5-marked-family-activity}: after absolute values, each plaquette label belongs to exactly one \(X_i\) and contributes its corresponding factor of \(\vartheta(\beta)\).  Expanding both sources makes the two coefficient sums factor, which proves \eqref{eq:ch5-two-source-family-activity}; a polymer incident to both sources is still counted only once.\endgroup{} Every ordinary polymer attached directly to the source contains a plaquette in the collar \(\partial_\square B\).  \begingroup{}For every plaquette \(p\), the animal count gives the source-majorant estimate
\begin{equation}
 \sum_{X\ni p}
 e^{\kappa_d(\beta)|X|}\vartheta(\beta)^{|X|}e^{|X|}
 \le
 \sum_{n\ge1}A_d^{n-1}x_\beta^n
 =S_\beta.
 \label{eq:ch5-source-majorant-animal-count}
\end{equation}
This estimate uses the separate nonnegative source majorant, not the ordinary polymer activities in \eqref{eq:ch5-anchored-sum}.  Choose one collar plaquette canonically for every directly attached polymer.  After \eqref{eq:ch5-marked-family-activity} is weighted, dropping mutual compatibility enlarges the sum; exponentiating the independent anchored sums over at most \(2(d-1)|B|\) collar plaquettes then proves \eqref{eq:ch5-source-family-bound}.\endgroup{}
\end{proof}\begingroup{}
\begin{lemma}[Fixed external-root bound]
\label{lem:ch5-fixed-external-root}
Assume that the weighted ordinary activities \(z_{\beta,\kappa}\) satisfy the Koteck\'y-Preiss criterion with \(a(X)=|X|\), and define the ordinary rooted branch factor
\begin{equation}
 \mathcal R_{\mathrm{ord}}(X)
 :=\sum_{n\ge1}\frac1{(n-1)!}
   \sum_{X_2,\ldots,X_n}
   |\phi^T(X,X_2,\ldots,X_n)|
   \prod_{j=2}^n|z_{\beta,\kappa}(X_j)|.
 \label{eq:ch5-ordinary-root-factor}
\end{equation}
Then \(\mathcal R_{\mathrm{ord}}(X)\le e^{|X|}\).  Let \(\sigma\) be a fixed external root, carrying no ordinary-polymer activity, and let \(\mathscr F_\sigma^{(s)}\) be the labelled \(s\)-tuples of distinct mutually compatible ordinary polymers directly incident to \(\sigma\).  Suppose that their joint source coefficient, after the source norm has been factored out, satisfies
\begin{equation}
 |w_\sigma(X_1,\ldots,X_s)|
 \le \prod_{i=1}^s u_\sigma(X_i),
 \qquad u_\sigma(X)\ge0,
 \label{eq:ch5-external-root-family-majorant}
\end{equation}
with every ordinary polymer counted once.  Put
\begin{equation}
 \mathfrak b_\sigma
 :=\sum_{X:X\not\sim\sigma}
 u_\sigma(X)e^{|X|}.
 \label{eq:ch5-external-root-mass}
\end{equation}
The absolute one-source rooted sum is
\begin{equation}
 \mathcal R_\sigma
 :=\sum_{s\ge0}\frac1{s!}
   \sum_{\boldsymbol X\in\mathscr F_\sigma^{(s)}}
   |w_\sigma(\boldsymbol X)|
   \prod_{i=1}^s\mathcal R_{\mathrm{ord}}(X_i)
 \le e^{\mathfrak b_\sigma}.
 \label{eq:ch5-one-external-root-bound}
\end{equation}
For a source insertion \(H\), let \(\mathscr I_H\) be its ordinary-polymer incidence set, let \(\mathscr F_H^{(s)}\) be the labelled \(s\)-tuples of distinct mutually compatible members of \(\mathscr I_H\), and let \(W_H^{(\kappa)}(\boldsymbol C)\) be the weighted coefficient of the complete compatible incidence family \(\boldsymbol C\subset\mathscr I_H\).  Suppose that, with source norm \(N_H\),
\begin{equation}
 |W_H^{(\kappa)}(\boldsymbol C)|
 \le N_H\prod_{X\in\boldsymbol C}u_H(X),
 \qquad
 |z_{\beta,\kappa}(X)|\le u_H(X)
 \quad(X\in\mathscr I_H).
 \label{eq:ch5-complete-source-family-bound}
\end{equation}
For a finite compatible \(\boldsymbol A\subset\mathscr I_H\), define the weighted incidence M\"obius coefficient
\begin{equation}
 \widehat W_H^{(\kappa)}(\boldsymbol A)
 :=\sum_{\boldsymbol B\subseteq\boldsymbol A}
 (-1)^{|\boldsymbol A\setminus\boldsymbol B|}
 W_H^{(\kappa)}(\boldsymbol B)
 \prod_{X\in\boldsymbol A\setminus\boldsymbol B}
 z_{\beta,\kappa}(X).
 \label{eq:ch5-source-Mobius-coefficient}
\end{equation}
Equivalently,
\begin{equation}
 W_H^{(\kappa)}(\boldsymbol C)
 =\sum_{\boldsymbol A\subseteq\boldsymbol C}
 \widehat W_H^{(\kappa)}(\boldsymbol A)
 \prod_{X\in\boldsymbol C\setminus\boldsymbol A}
 z_{\beta,\kappa}(X).
 \label{eq:ch5-source-Mobius-convolution}
\end{equation}
Let \(\mathscr Z_H^{(\kappa)}\) be the marked numerator, let \(\mathscr Z^{(\kappa)}=\Xi_{\mathscr P}(z_{\beta,\kappa})\) be the vacuum polymer partition series, and put
\begin{equation}
 \mathscr E_H^{(\kappa)}
 :=\frac{\mathscr Z_H^{(\kappa)}}{\mathscr Z^{(\kappa)}}.
 \label{eq:ch5-normalized-insertion-series}
\end{equation}
For \(\boldsymbol A\in\mathscr F_H^{(s)}\), set
\begin{equation}
 \mathscr P(\boldsymbol A)
 :=\{Y:Y\sim X\text{ for every }X\in\boldsymbol A\},
 \qquad
 Q_\kappa(\boldsymbol A)
 :=\frac{\Xi_{\mathscr P(\boldsymbol A)}(z_{\beta,\kappa})}
         {\Xi_{\mathscr P}(z_{\beta,\kappa})}.
 \label{eq:ch5-compatible-partition-ratio}
\end{equation}
The exact normalized insertion series is
\begin{equation}
 \mathscr E_H^{(\kappa)}
 =\sum_{s\ge0}\frac1{s!}
   \sum_{\boldsymbol A\in\mathscr F_H^{(s)}}
   \widehat W_H^{(\kappa)}(\boldsymbol A)
   Q_\kappa(\boldsymbol A).
 \label{eq:ch5-normalized-insertion-expansion}
\end{equation}
For a normally convergent labelled activity series
\begin{equation}
 \begin{aligned}
 \mathscr A
 &=\sum_{n\ge0}\frac1{n!}
   \sum_{Y_1,\ldots,Y_n}A_n(Y_1,\ldots,Y_n)\\
 &\quad{}\times\prod_{i=1}^n z_{\beta,\kappa}(Y_i),
 \end{aligned}
 \label{eq:ch5-labelled-activity-series}
\end{equation}
including any marked-family weights in \(A_n\), set
\begin{equation}
 \|\mathscr A\|_{\mathrm{abs}}
 :=\sum_{n\ge0}\frac1{n!}
   \sum_{Y_1,\ldots,Y_n}
   |A_n(Y_1,\ldots,Y_n)|
   \prod_i|z_{\beta,\kappa}(Y_i)|.
 \label{eq:ch5-absolute-series-norm}
\end{equation}
When an incidence M\"obius coefficient is present, every ordinary activity displayed inside \eqref{eq:ch5-source-Mobius-coefficient} is expanded and counted in this norm.
The Cauchy product satisfies
\begin{equation}
 \|\mathscr A\mathscr B\|_{\mathrm{abs}}
 \le\|\mathscr A\|_{\mathrm{abs}}
      \|\mathscr B\|_{\mathrm{abs}}.
 \label{eq:ch5-absolute-series-algebra}
\end{equation}
Writing \(|\boldsymbol A|\) here for the number of polymers in the family, the complete-family bounds imply
\begin{equation}
 |\widehat W_H^{(\kappa)}(\boldsymbol A)|
 \le N_H2^{|\boldsymbol A|}
       \prod_{X\in\boldsymbol A}u_H(X),
 \label{eq:ch5-source-Mobius-bound}
\end{equation}
and hence
\begin{equation}
 \|\mathscr E_H^{(\kappa)}\|_{\mathrm{abs}}
 \le N_H\exp\!\left\{
       2\sum_{X\in\mathscr I_H}u_H(X)e^{|X|}\right\}.
 \label{eq:ch5-normalized-insertion-bound}
\end{equation}
For two fixed external roots \(\sigma,\tau\), suppose that the separate complete-family bounds hold with source norms \(N_\sigma,N_\tau\), and that the simultaneous insertion has source norm \(N_\sigma N_\tau\) and is dominated on the union incidence set by assigning every polymer to exactly one incident source and using its corresponding majorant.  A polymer incident to both roots is assigned once.  Suppose also that marked coefficients factor over augmented connected components when the two source labels are retained.  If \(\widehat{\mathscr Z}^{(\kappa)}(s,t)=\mathscr Z^{(\kappa)}(s,t)/\mathscr Z^{(\kappa)}(0,0)\) is the normalized two-source generating series, set
\begin{equation}
 \mathscr E_\sigma^{(\kappa)}
 :=\left.\partial_s\widehat{\mathscr Z}^{(\kappa)}(s,t)\right|_{0},
 \quad
 \mathscr E_\tau^{(\kappa)}
 :=\left.\partial_t\widehat{\mathscr Z}^{(\kappa)}(s,t)\right|_{0},
 \quad
 \mathscr E_{\sigma\tau}^{(\kappa)}
 :=\left.\partial_s\partial_t
       \widehat{\mathscr Z}^{(\kappa)}(s,t)\right|_{0}.
 \label{eq:ch5-two-source-insertion-coefficients}
\end{equation}
Define the exact global cumulant series
\begin{equation}
 \mathscr C_{\sigma,\tau}^{(\kappa)}
 :=\mathscr E_{\sigma\tau}^{(\kappa)}
   -\mathscr E_\sigma^{(\kappa)}
    \mathscr E_\tau^{(\kappa)}
 =\left.\partial_s\partial_t
   \log\mathscr Z^{(\kappa)}(s,t)\right|_{s=t=0}.
 \label{eq:ch5-global-source-cumulant}
\end{equation}
With \(\mathfrak b_\sigma\) and \(\mathfrak b_\tau\) denoting the corresponding masses \eqref{eq:ch5-external-root-mass},
\begin{equation}
 \|\mathscr C_{\sigma,\tau}^{(\kappa)}\|_{\mathrm{abs}}
 \le2N_\sigma N_\tau
       e^{2(\mathfrak b_\sigma+\mathfrak b_\tau)}.
 \label{eq:ch5-two-source-weighted-bound}
\end{equation}
The augmented incompatibility graph has vertices \(\{\sigma,\tau,X_1,\ldots,X_s\}\), a source edge from a source to each incident polymer, an ordinary edge between incompatible ordinary polymers, and a direct source edge only when the two source supports overlap.  In the labelled Mayer expansion, the global cumulant cancels every graph term whose selected graph components do not connect both sources.  Consequently, if \(b_\sigma\ge2\mathfrak b_\sigma\) and \(b_\tau\ge2\mathfrak b_\tau\), the corresponding unweighted exact connected marked series, after the two source norms are omitted, is at most
\begin{equation}
 2e^{b_\sigma+b_\tau}e^{-\kappa R}
 \label{eq:ch5-two-external-root-bound}
\end{equation}
whenever every surviving nonzero monomial has total ordinary-polymer size at least \(R\).  The zero-polymer coefficient cancels for disjoint source supports and may remain only for overlapping supports, when \(R=0\).
\end{lemma}
\begin{proof}
Equation~\eqref{eq:ch5-ordinary-root-factor} is the left-hand side of the anchored estimate \eqref{eq:ch5-KP-anchored}, so Theorem~\ref{thm:ch5-KP} gives \(\mathcal R_{\mathrm{ord}}(X)\le e^{|X|}\).  The external root is not included in the ordinary polymer set and no Koteck\'y-Preiss inequality is imposed on it.  Apply \eqref{eq:ch5-external-root-family-majorant} before summing the source-family members.  Since the tuples in \(\mathscr F_\sigma^{(s)}\) are labelled, the factor \(1/s!\) in \eqref{eq:ch5-one-external-root-bound} is exactly the unordered-family normalization used in \eqref{eq:ch5-source-family-bound}.  Dropping compatibility then gives
\begin{equation}
 \mathcal R_\sigma
 \le\sum_{s\ge0}\frac1{s!}
 \left(
  \sum_{X:X\not\sim\sigma}u_\sigma(X)e^{|X|}
 \right)^s
 =e^{\mathfrak b_\sigma}.
\end{equation}
For a fixed source-incidence family, put
\begin{equation}
 D_\kappa(\boldsymbol X)
 :=\log\Xi_{\mathscr P}(z_{\beta,\kappa})
   -\log\Xi_{\mathscr P(\boldsymbol X)}(z_{\beta,\kappa}),
 \qquad Q_\kappa(\boldsymbol X)=e^{-D_\kappa(\boldsymbol X)}.
 \label{eq:ch5-partition-ratio-log}
\end{equation}
The series for \(D_\kappa(\boldsymbol X)\) consists exactly of ordinary clusters containing a polymer incompatible with at least one member of \(\boldsymbol X\).  Marking one such occurrence and applying \eqref{eq:ch5-KP-anchored} gives
\begin{align}
 \|D_\kappa(\boldsymbol X)\|_{\mathrm{abs}}
 &\le\sum_{Y:Y\not\sim\boldsymbol X}
       |z_{\beta,\kappa}(Y)|e^{|Y|} \notag\\
 &\le\sum_{i=1}^s
       \sum_{Y:Y\not\sim X_i}
       |z_{\beta,\kappa}(Y)|e^{|Y|}
 \le\sum_{i=1}^s|X_i|.
 \label{eq:ch5-atomic-family-KP}
\end{align}
Consequently the coefficientwise exponential estimate gives \(\|Q_\kappa(\boldsymbol X)\|_{\mathrm{abs}}\le e^{\sum_i|X_i|}\).  To prove the exact normalization, write the marked numerator as the sum over complete compatible source-incidence families and ordinary compatible families that are nonincident to the source.  Substitution of \eqref{eq:ch5-source-Mobius-convolution} and union of the polymers in \(\boldsymbol C\setminus\boldsymbol A\) with the nonincident family give
\begin{equation}
 \mathscr Z_H^{(\kappa)}
 =\sum_{s\ge0}\frac1{s!}
   \sum_{\boldsymbol A\in\mathscr F_H^{(s)}}
   \widehat W_H^{(\kappa)}(\boldsymbol A)
   \Xi_{\mathscr P(\boldsymbol A)}(z_{\beta,\kappa}).
 \label{eq:ch5-source-numerator-Mobius-expansion}
\end{equation}
Indeed, after a full compatible family \(\boldsymbol\Gamma\) is fixed, summing over \(\boldsymbol A\subseteq\boldsymbol\Gamma\cap\mathscr I_H\) reconstructs \(W_H^{(\kappa)}(\boldsymbol\Gamma\cap\mathscr I_H)\) by \eqref{eq:ch5-source-Mobius-convolution}.  Division by \(\mathscr Z^{(\kappa)}\) proves \eqref{eq:ch5-normalized-insertion-expansion} without omitting or duplicating an incident polymer.

The triangle inequality in \eqref{eq:ch5-source-Mobius-coefficient} and \eqref{eq:ch5-complete-source-family-bound} give
\begin{equation}
 \begin{aligned}
 |\widehat W_H^{(\kappa)}(\boldsymbol A)|
 &\le N_H\sum_{\boldsymbol B\subseteq\boldsymbol A}
   \prod_{X\in\boldsymbol B}u_H(X)
   \prod_{X\in\boldsymbol A\setminus\boldsymbol B}u_H(X)\\
 &=N_H2^{|\boldsymbol A|}
   \prod_{X\in\boldsymbol A}u_H(X),
 \end{aligned}
\end{equation}
which is \eqref{eq:ch5-source-Mobius-bound}.  Substitution in \eqref{eq:ch5-normalized-insertion-expansion}, followed by the labelled factor \(1/s!\), the estimate for \(Q_\kappa\), and dropping compatibility, gives
\begin{equation}
 \begin{aligned}
 \|\mathscr E_H^{(\kappa)}\|_{\mathrm{abs}}
 &\le N_H\sum_{s\ge0}\frac1{s!}
 \left(
  2\sum_{X\in\mathscr I_H}u_H(X)e^{|X|}
 \right)^s\\
 &=N_H\exp\!\left\{
  2\sum_{X\in\mathscr I_H}u_H(X)e^{|X|}\right\},
 \end{aligned}
\end{equation}
which proves \eqref{eq:ch5-normalized-insertion-bound}.  Apply this bound to \(\sigma\), \(\tau\), and the simultaneous insertion \(\sigma\tau\), retaining the two distinct source marks in the last series.  The once-only assignment on the union incidence set gives
\begin{equation}
 \|\mathscr E_{\sigma\tau}^{(\kappa)}\|_{\mathrm{abs}}
 \le N_\sigma N_\tau
       e^{2(\mathfrak b_\sigma+\mathfrak b_\tau)},
 \qquad
 \|\mathscr E_\sigma^{(\kappa)}
        \mathscr E_\tau^{(\kappa)}\|_{\mathrm{abs}}
 \le N_\sigma N_\tau
       e^{2(\mathfrak b_\sigma+\mathfrak b_\tau)},
\end{equation}
where the second estimate uses \eqref{eq:ch5-absolute-series-algebra}.  The triangle inequality proves \eqref{eq:ch5-two-source-weighted-bound}.  Crucially, this subtraction is made between the two complete normalized series before absolute values are taken.  The Boolean transform \eqref{eq:ch5-source-Mobius-coefficient} preserves products over disjoint augmented components because both the complete-family coefficient and the ordinary-activity product factor there.  Expand the two normalized series into labelled Mayer graphs before collecting equal activity monomials.  The labelled exponential formula cancels every graph term in which the two source marks lie in distinct selected graph components.  Consequently, every nonzero coefficient remaining in the global cumulant is supported on a tuple whose full augmented incompatibility graph contains a source-to-source path, including ordinary-polymer bridges between otherwise separate source-incidence families.  Every spanning tree of such a graph has a unique source-to-source path.  If its ordinary vertices are \(X_1,\ldots,X_m\), choose collar plaquettes at the two endpoints.  Connectivity inside \(X_i\) costs at most \(|X_i|-1\) plaquette-adjacency edges, and each of the \(m-1\) incompatibility edges between successive polymers costs at most one.  Hence the collar distance is at most \(\sum_i(|X_i|-1)+(m-1)\le\sum_i|X_i|\), which is no larger than the total size of all ordinary-polymer occurrences.  Restoring \(e^{-\kappa|X|}\) once at every occurrence therefore contributes at most \(e^{-\kappa R}\) and proves \eqref{eq:ch5-two-external-root-bound}.  The zero-polymer coefficient has the stated cancellation property.
\end{proof}
\endgroup{}\begin{theorem}[Uniform exponential clustering]
\label{thm:ch5-exponential-clustering}
\label{thm:abstract-clustering}
\label{thm:source-cluster}
Let \(\beta\in\mathcal D_d\), and let
\(F,G\in\mathscr A_{\mathrm{PW}}^{\mathrm{inv}}\) be supported on bond sets
\(B_F,B_G\).  In every finite volume,
\begin{equation}
\label{eq:ch5-exponential-clustering}
 \left|
  \langle FG\rangle_{\Lambda,\beta}
  -\langle F\rangle_{\Lambda,\beta}
   \langle G\rangle_{\Lambda,\beta}
 \right|
 \le
 C_\beta(F,G)
 e^{-\kappa_d(\beta)d_\square(B_F,B_G)},
\end{equation}
where
\begin{equation}
\label{eq:ch5-clustering-constant}
 C_\beta(F,G)
 =
 2e^2\|F\|_{\mathrm{PW}}\|G\|_{\mathrm{PW}}
 \exp\{4(d-1)S_\beta(|B_F|+|B_G|)\}.
\end{equation}
The exponent is independent of the volume, the supports, and the observables. Equivalently one may use any finite lower bound $R$ for all such walk lengths with $R=0$ for intersecting bond sets. For disjoint supports with no connecting walk the covariance vanishes.
\end{theorem}\begin{proof}
At zero coupling, disjoint supports factorize by product Haar integration. For overlapping supports use the elementary bound $2\|F\|_\infty\|G\|_\infty$ and $S_\beta=0$. For positive coupling introduce
\begin{equation}
\label{eq:ch5-source-Z}
 \mathcal Z_\Lambda(s,t)
 =
 \frac1{Z_\Lambda(\beta)}
 \int e^{sF+tG}
 \prod_{p}w_\beta(U_p)\prod_{e} dU_e.
\end{equation}
By \cref{thm:ch5-volume-uniform-cluster}, the normalized integral stays in the open right half-plane near zero uniformly in the volume. Differentiation of this exponential integral and its logarithm gives
\begin{equation}
\label{eq:ch5-covariance-source}
 \left.\partial_s\partial_t\log\mathcal Z_\Lambda(s,t)\right|_{s=t=0}
 =
 \langle FG\rangle_{\Lambda,\beta}
 -\langle F\rangle_{\Lambda,\beta}
  \langle G\rangle_{\Lambda,\beta}.
\end{equation}
Use the full cumulant subtraction in \cref{lem:ch5-fixed-external-root} before taking absolute values. For disjoint supports any surviving contribution must have an incompatibility chain connecting the two collars. Let $R$ be a finite lower bound as above. When supports overlap we take $R=0$ and need no chain.  Consecutive incompatible plaquette polymers have touching or adjacent supports, so the sum of their cardinalities is at least \(R\).  Replacing original activities by the weighted activities therefore produces the factor \(e^{-\kappa_d(\beta)R}\).  \begingroup{}Define the nonnegative attachment majorant
\begin{equation}
 \zeta_{\beta,\kappa}(X)
 :=e^{\kappa_d(\beta)|X|}\vartheta(\beta)^{|X|}.
 \label{eq:ch5-source-attachment-majorant}
\end{equation}
The family estimates \eqref{eq:ch5-marked-family-activity} and \eqref{eq:ch5-two-source-family-activity} give, for every finite source-incident family \(\boldsymbol X=(X_1,\ldots,X_s)\),
\begin{align}
 e^{\kappa_d(\beta)\sum_i|X_i|}
 |z_\beta^F(\boldsymbol X)|
 &\le\|F\|_{\mathrm{PW}}
 \prod_i\zeta_{\beta,\kappa}(X_i),
 \notag\\
 e^{\kappa_d(\beta)\sum_i|X_i|}
 |z_\beta^G(\boldsymbol X)|
 &\le\|G\|_{\mathrm{PW}}
 \prod_i\zeta_{\beta,\kappa}(X_i),
 \label{eq:ch5-marked-attachment-domination}
\end{align}
and, when the family is incident to either or both sources,
\begin{equation}
 e^{\kappa_d(\beta)\sum_i|X_i|}
 |z_\beta^{F,G}(\boldsymbol X)|
 \le\|F\|_{\mathrm{PW}}\|G\|_{\mathrm{PW}}
 \prod_i\zeta_{\beta,\kappa}(X_i).
 \label{eq:ch5-two-marked-attachment-domination}
\end{equation}
Every ordinary polymer occurs once in these products, including a polymer incident to both sources.  Regard \(F\), \(G\), and \(FG\) as the three insertions in \eqref{eq:ch5-normalized-insertion-series}.  For \(FG\), use \(\|FG\|_{\mathrm{PW}}\le\|F\|_{\mathrm{PW}}\|G\|_{\mathrm{PW}}\) and the majorant \(\zeta_{\beta,\kappa}\) on the union of the two incidence sets, assigning a polymer meeting both collars exactly once.  The ordinary weighted activity estimate also gives \(|z_{\beta,\kappa}(X)|\le\zeta_{\beta,\kappa}(X)\).  Thus \eqref{eq:ch5-marked-attachment-domination} and \eqref{eq:ch5-two-marked-attachment-domination} verify the complete-family and activity bounds in Lemma~\ref{lem:ch5-fixed-external-root}.  Distinct connected components of the augmented graph involve disjoint bond-variable sets, so normalized product Haar measure factorizes their marked coefficients exactly.  The exact identity \eqref{eq:ch5-covariance-source} is therefore the global cumulant \eqref{eq:ch5-global-source-cumulant}; hence the cancellation of all nonjoining configurations occurs before its absolute-series norm is taken.  Put
\begin{equation}
 L_F=2(d-1)S_\beta|B_F|,
 \qquad
 L_G=2(d-1)S_\beta|B_G|.
 \label{eq:ch5-source-root-masses}
\end{equation}
The separate source-majorant estimate \eqref{eq:ch5-source-majorant-animal-count} gives \(\sum_{X\ni p}\zeta_{\beta,\kappa}(X)e^{|X|}\le S_\beta\); the collar estimate therefore gives \(\mathfrak b_{\sigma_F}\le L_F\) and \(\mathfrak b_{\sigma_G}\le L_G\).  The incidence M\"obius bound doubles these masses and no ordinary-polymer Koteck\'y-Preiss weight is changed.  Treat the two differentiated source marks as fixed external roots and choose the budgets
\begin{equation}
 b_{\sigma_F}=2L_F+1,
 \qquad
 b_{\sigma_G}=2L_G+1.
 \label{eq:ch5-source-root-budgets}
\end{equation}
Lemma~\ref{lem:ch5-fixed-external-root}, the marked-activity estimate, and the joining-size bound therefore give
\begin{equation}
 2e^{b_{\sigma_F}+b_{\sigma_G}}
 \|F\|_{\mathrm{PW}}\|G\|_{\mathrm{PW}}
 e^{-\kappa_d(\beta)R}
 =C_\beta(F,G)e^{-\kappa_d(\beta)R}.
\end{equation}
The two added units enlarge only the fixed-source budgets; the factor two multiplying each \(L\) is the explicit worst-case incidence M\"obius loss and does not assert unused slack in the ordinary-polymer criterion.  If the supports are disjoint with no connecting walk, let $R$ tend to infinity. This proves \eqref{eq:ch5-exponential-clustering}.\endgroup{}
\end{proof}\begin{corollary}[Infinite-volume strong-coupling state]
\label{cor:ch5-infinite-volume-state}
Take $\beta\in\mathcal D_d$. Allow free exhaustions containing eventually each fixed bond and plaquette, periodic tori with every side tending to infinity, and more generally any family of probability laws on the full lattice satisfying the following interior condition. For each fixed bond $e$ and finite test support $B$, eventually the expectation of every continuous cylinder on $B$ is unchanged by refreshing $U_e$ from the normalized Wilson density of the incident plaquettes given the other links. Every bounded Borel gauge-invariant observable on a fixed finite bond set has a thermodynamic-limit expectation in \(\mathcal D_d\), independent of these boundary conditions. The limit is the unique probability law satisfying the one-link equations on all continuous cylinders. The resulting state \(\omega_\beta\) is translation and gauge invariant. The clustering estimate \eqref{eq:ch5-exponential-clustering} holds with its stated prefactor for finite Peter-Weyl insertions.
\end{corollary}\begin{proof}
The interior equations hold in an exhaustive free volume once the link and its incident plaquettes are present. On periodically extended fields they hold once the torus projection is injective on the test and update coordinates together, because the single-link refresh then changes just the intended test coordinate. A weak limit point of the free laws exists by compactness and satisfies the one-link equations by continuity of the refresh.

Here is a direct comparison argument. Write $m=d-1$, $t=\vartheta(\beta)$ and
\begin{equation}
 R=\left(\frac{1+t}{1-t}\right)^{2m},\qquad \alpha=12m(R-1)<1.
\end{equation}
Indeed $(12m+1)4mt<1$ follows from $\eta_d<1$ using $e>5/2$ and $\Delta_d=8m-4$. Then $1/R\ge 1-4mt>12m/(12m+1)$. Each plaquette factor divided by $a_0$ is in $[1-t,1+t]$. Thus the conditional density of a link lies between $1/R$ and $R$ relative to Haar, and depends on at most $6m$ other links.

Bound differences of a continuous cylinder on two fields by the sum of nonnegative coordinate costs over differing links. Refreshing one link removes its cost and adds at most $2(R-1)$ times that cost to each neighbor. Indeed the two normalized densities differ by at most $2(R-1)$ and integrate to the same mass, so one may subtract a fixed value of the integrand in the refreshed variable. In one sweep process all initially charged links, leaving newly generated costs for the next sweep or processing them earlier. Total cost decreases to at most $\alpha$ times the initial total. Any fixed number of sweeps involves finitely many tests and supports, so eventually the two laws being compared leave the successive expectations unchanged. After $k$ sweeps their difference is bounded by twice the initial total cost times $\alpha^k$.

For tests on $B$ bounded by $M$, take initial costs $2M$ on $B$ and zero elsewhere. The comparison holds simultaneously for all continuous tests with this bound. For each pair of finite marginals approximate a bounded Borel test in $L^1$ of their sum by continuous tests with the same bound, using radial truncation. This proves convergence to the weak limit point for every bounded Borel cylinder and uniqueness on all finite marginals. Gauge transformations preserve the one-link equations by Haar invariance and conjugation invariance of the action. Translation invariance also follows by convergence of the translation-invariant torus laws. Finally a lower bound for all infinite-lattice collar walks works in every free subvolume. Apply \eqref{eq:ch5-exponential-clustering} in the free exhaustion and pass to the limit in the three cylinder expectations.
\end{proof}\Dtopic{technical.16}{The transfer gap at fixed lattice spacing}
\begin{proposition}[Reflection positivity and fixed-spacing reconstruction]
\label{prop:ch5-infinite-volume-OS}
Let \(0<\beta\in\mathcal D_d\).  The thermodynamic-limit state \(\omega_\beta\) is reflection positive with respect to every coordinate hyperplane whose reflection preserves the lattice.  With respect to a time reflection through a half-integer hyperplane, the discrete Osterwalder-Schrader construction produces a Hilbert space \(\mathscr H_{a,\beta}\), a cyclic unit vector \(\Omega_{a,\beta}\), and a nonnegative self-adjoint contraction \(T_{a,\beta}\) such that, for time-zero local observables \(F,G\) and integers \(n\ge0\),
\begin{equation}
\label{eq:ch5-infinite-OS-correlation}
 \langle [F],T_{a,\beta}^{\,n}[G]\rangle
 =
 \omega_\beta\bigl(\Theta F^*\,\tau_nG\bigr).
\end{equation}
Here brackets denote equivalence classes modulo the null space of the reflection-positive form.  The linear span of local time-zero vectors is dense.
\end{proposition}\begin{proof}
For each finite reflection-symmetric cylinder, the Wilson measure is reflection positive by the positive character factorization of the plaquette weights crossing the reflection plane; this is the lattice gauge-theory reflection-positivity theorem of Osterwalder and Seiler \cite{r12,r13}.  If \(F\) is a positive-time cylinder function, its reflection form depends on finitely many links.  The finite-volume expectations converge to \(\omega_\beta\) by \cref{cor:ch5-infinite-volume-state}; hence the nonnegative finite-volume forms converge to
\(\omega_\beta(\Theta F^*F)\), which is nonnegative.  Reflection positivity therefore passes to the thermodynamic limit. For completeness, let \(\mathscr A_+\) denote the algebra of bounded cylinder functions supported in the nonnegative-time half-lattice and define
\begin{equation}
\label{eq:ch5-OS-form}
 (F,G)_{\mathrm{OS}}
 =
 \omega_\beta(\Theta F^*G).
\end{equation}
Reflection positivity makes this form positive semidefinite.  Quotienting by its null space and completing gives \(\mathscr H_{a,\beta}\); the class of the constant function is the cyclic unit vector \(\Omega_{a,\beta}\).  Link-reflection positivity implies that one-step positive-time translation descends to a nonnegative symmetric contraction on the quotient.  Its closure is \(T_{a,\beta}\).  Translation invariance and iteration give \eqref{eq:ch5-infinite-OS-correlation}.  The density assertion follows because the Hilbert space is, by definition, the completion of local positive-time classes, and the Markov time-slice factorization of the Wilson action identifies their span with the closure of time-zero local vectors.  The complete lattice reconstruction and this time-slice identification are established in \cite{r12,r13}.
\end{proof}
Let the spatial lattice be the \((d-1)\)-dimensional torus
\(\Lambda_L^{\mathrm s}\), let
\(\mathscr X_L=G^{E_{\mathrm s}(L)}\), and let
\begin{equation}
 \mathscr H_L^{\mathrm{phys}}
 =L^2(\mathscr X_L)^{G^{V_{\mathrm s}(L)}}.
\end{equation}
The one-slab Wilson kernel in temporal gauge is
\begin{equation}
\label{eq:ch5-transfer-kernel}
 K_{\beta,L}(U',U)
 =
 e^{V_{\beta,L}(U')/2}
 \left(\prod_{e\in E_{\mathrm s}(L)}
 w_\beta(U'_eU_e^{-1})\right)
 e^{V_{\beta,L}(U)/2},
\end{equation}
where
\begin{equation}
\label{eq:ch5-spatial-potential}
 V_{\beta,L}(U)
 =
 \sum_{p\in P_{\mathrm s}(L)}
 \frac{\beta}{D}\operatorname{Re}\chi_\varrho(U_p).
\end{equation}\begin{proposition}[Transfer operator]
\label{prop:ch5-transfer-operator}
The integral operator \(\mathbb T_{\beta,L}\) with kernel
\eqref{eq:ch5-transfer-kernel} is compact, self-adjoint, positive in operator order, and positivity improving for every $\beta\ge0$. It is injective for $\beta>0$. At $\beta=0$ its kernel equals one and it sends $f$ to the constant $\int f\,dU$, annihilating every mean-zero vector.  It commutes with the spatial gauge group.  Its spectral radius is a simple eigenvalue with a strictly positive continuous gauge-invariant eigenfunction.  After division by the spectral radius, the physical transfer operator \(T_{\beta,L}\) satisfies
\begin{equation}
\label{eq:ch5-transfer-normalized}
 0\le T_{\beta,L}\le I,
 \qquad
 T_{\beta,L}\Omega_{\beta,L}=\Omega_{\beta,L},
 \qquad
 \|\Omega_{\beta,L}\|=1.
\end{equation}
\end{proposition}\begin{proof}
The kernel is continuous on the compact space
\(\mathscr X_L\times\mathscr X_L\), so the operator is Hilbert-Schmidt and compact.  It is symmetric because \(w_\beta(g^{-1})=w_\beta(g)\).  The kernel
\(w_\beta(u'u^{-1})\) is positive definite: on the irreducible Peter-Weyl block \(\lambda\), its convolution multiplier is
\(a_\lambda(\beta)/d_\lambda\ge0\).  Products of positive-definite kernels remain positive definite, and conjugation by multiplication with the positive function
\(e^{V_{\beta,L}/2}\) preserves operator positivity.  By \cref{lem:ch5-tensor-generation}, every one-link convolution multiplier is strictly positive when \(\beta>0\).  For $\beta>0$ the tensor-product convolution on all spatial bonds is therefore injective, and multiplication by \(e^{V_{\beta,L}/2}\) is boundedly invertible on the compact configuration space; hence \(\mathbb T_{\beta,L}\) is injective.  At $\beta=0$ all the factors equal one, giving the stated averaging formula directly. At all these couplings, since the kernel is pointwise strictly positive, the operator is positivity improving.  Jentzsch's theorem gives a simple top eigenvalue and a strictly positive continuous eigenfunction \cite{Schaefer1974}.  Gauge covariance of the kernel implies commutation with the gauge group; simplicity forces the positive top eigenfunction to be gauge invariant.  Division by the spectral radius gives \eqref{eq:ch5-transfer-normalized}.
\end{proof}For physical lattice spacing $a>0$ and $\beta>0$, define
\begin{equation}
\label{eq:ch5-Hamiltonian}
 H_{a,\beta,L}=-a^{-1}\log T_{\beta,L}
\end{equation}
by spectral calculus.\begin{proposition}[Transfer Hamiltonian]
\label{prop:ch5-transfer-Hamiltonian}
Let \(\beta>0\).  The operator \(H_{a,\beta,L}\) is a densely defined nonnegative self-adjoint operator on \(\mathscr H_L^{\mathrm{phys}}\), with domain
\begin{equation}
\label{eq:ch5-H-domain}
 \mathcal D(H_{a,\beta,L})
 =
 \left\{
 f\in\mathscr H_L^{\mathrm{phys}}:
 \int_{(0,1]}a^{-2}|\log\lambda|^2\,
 d\langle f,E_{\beta,L}(\lambda)f\rangle<\infty
 \right\},
\end{equation}
where \(E_{\beta,L}\) is the spectral resolution of \(T_{\beta,L}\).  It satisfies
\begin{equation}
\label{eq:ch5-T-exp-H}
 T_{\beta,L}=e^{-aH_{a,\beta,L}},
 \qquad
 H_{a,\beta,L}\Omega_{\beta,L}=0.
\end{equation}
\end{proposition}\begin{proof}
By \cref{prop:ch5-transfer-operator}, \(T_{\beta,L}\) is a nonnegative self-adjoint contraction.  Its injectivity implies
\(E_{\beta,L}(\{0\})=0\).  The Borel function
\(h_a(\lambda)=-a^{-1}\log\lambda\) on \((0,1]\) is real and nonnegative.  The unbounded spectral calculus therefore defines the self-adjoint operator \(h_a(T_{\beta,L})\) on the domain \eqref{eq:ch5-H-domain}.  This domain is dense because the spectral subspaces
\(E_{\beta,L}([\varepsilon,1])\mathscr H_L^{\mathrm{phys}}\),
\(\varepsilon>0\), have dense union when the zero spectral projection vanishes.  Functional calculus gives \eqref{eq:ch5-T-exp-H}.  The vacuum identity follows from \(T_{\beta,L}\Omega_{\beta,L}=\Omega_{\beta,L}\).
\end{proof}\begin{lemma}[Moment bound implies spectral support]
\label{lem:ch5-moment-support}
Let \(T\) be a nonnegative self-adjoint contraction.  If
\begin{equation}
\label{eq:ch5-moment-bound}
 0\le\langle\psi,T^n\psi\rangle\le C_\psi q^n
 \qquad(n\ge0)
\end{equation}
for some \(q<1\), then the spectral measure of \(T\) associated with \(\psi\) is supported in \([0,q]\).
\end{lemma}\begin{proof}
If the spectral measure had positive mass in \([q+\varepsilon,1]\) for some \(\varepsilon>0\), then
\begin{equation}
 \langle\psi,T^n\psi\rangle
 \ge(q+\varepsilon)^n\nu_\psi([q+\varepsilon,1]),
\end{equation}
contradicting \eqref{eq:ch5-moment-bound} for large \(n\).
\end{proof}\begin{lemma}[Dense local vacuum core]
\label{lem:ch5-dense-vacuum-core}
The linear span of
\begin{equation}
\label{eq:ch5-local-vacuum-vectors}
 \left(
 F-\langle\Omega_{\beta,L},F\Omega_{\beta,L}\rangle
 \right)\Omega_{\beta,L},
 \qquad F\in\mathscr A_{\mathrm{PW}}^{\mathrm{inv}},
\end{equation}
is dense in \(\Omega_{\beta,L}^{\perp}\).
\end{lemma}\begin{proof}
The strictly positive continuous function \(\Omega_{\beta,L}\) has positive minimum and finite maximum on compact \(\mathscr X_L\).  Multiplication by it is therefore bounded and invertible.  The invariant Peter-Weyl algebra is dense by
\cref{lem:ch5-PW-properties}; multiplication by the vacuum preserves density.  Orthogonal projection onto \(\Omega_{\beta,L}^{\perp}\) gives the stated centered vectors.
\end{proof}\begin{theorem}[Volume-uniform finite-cutoff mass gap]
\label{thm:ch5-finite-cutoff-gap}
For \(0<\beta\in\mathcal D_d\) and every spatial size \(L\),
\begin{equation}
\label{eq:ch5-transfer-gap}
 \left\|
 T_{\beta,L}\big|_{\Omega_{\beta,L}^{\perp}}
 \right\|
 \le e^{-\kappa_d(\beta)}.
\end{equation}
Consequently
\begin{equation}
\label{eq:ch5-Hamiltonian-gap}
 \operatorname{spec}(H_{a,\beta,L})
 \subset
 \{0\}\cup[\kappa_d(\beta)/a,\infty),
\end{equation}
and the zero eigenvalue is simple.  Both bounds are uniform in \(L\).
\end{theorem}\begin{proof}
For \(F\in\mathscr A_{\mathrm{PW}}^{\mathrm{inv}}\), let
\begin{equation}
 \psi_F=
 \left(F-\langle\Omega_{\beta,L},F\Omega_{\beta,L}\rangle\right)
 \Omega_{\beta,L}.
\end{equation}
Time slicing gives
\begin{equation}
\label{eq:ch5-transfer-correlation}
 \langle\psi_F,T_{\beta,L}^n\psi_F\rangle
 =
 \omega_{\beta,L}^{\mathrm{vac}}(F_0^*F_n)
 -|\omega_{\beta,L}^{\mathrm{vac}}(F)|^2.
\end{equation}
Indeed, the finite-cylinder path integral is a matrix coefficient of powers of
\(\mathbb T_{\beta,L}\); sending the number of slabs before and after the insertions to infinity projects onto the simple top eigenvector.  This is the finite-cutoff Osterwalder-Schrader transfer construction \cite{r12,r13}. The finite-cylinder bound \eqref{eq:ch5-exponential-clustering} is uniform in the temporal length and passes to the vacuum limit.  The plaquette collars of two spatial one-slice observables separated by \(n\) time steps have distance at least \(n-1\).  Hence, after absorbing one factor \(e^{\kappa_d(\beta)}\) into the observable-dependent constant,
\begin{equation}
\label{eq:ch5-transfer-moments}
 0\le
 \langle\psi_F,T_{\beta,L}^n\psi_F\rangle
 \le C_F e^{-\kappa_d(\beta)n}.
\end{equation}
By \cref{lem:ch5-moment-support}, every such vector has spectral measure in
\([0,e^{-\kappa_d(\beta)}]\).  These vectors are dense in the vacuum-orthogonal space by \cref{lem:ch5-dense-vacuum-core}; therefore the spectral projection of \(T_{\beta,L}\) on
\((e^{-\kappa_d(\beta)},1]\) vanishes there.  This proves
\eqref{eq:ch5-transfer-gap}.  Applying \(-a^{-1}\log\) gives
\eqref{eq:ch5-Hamiltonian-gap}.  Vacuum simplicity follows from
\cref{prop:ch5-transfer-operator}.
\end{proof}\begin{corollary}[Transfer-form Poincar\'e inequality]
\label{cor:ch5-Poincare}
Define
\begin{equation}
\label{eq:ch5-transfer-form}
 \mathfrak t_{a,\beta,L}(f,f)
 =a^{-1}\langle f,(I-T_{\beta,L})f\rangle.
\end{equation}
Then
\begin{equation}
\label{eq:ch5-Poincare}
 \mathfrak t_{a,\beta,L}(f,f)
 \ge
 \frac{1-e^{-\kappa_d(\beta)}}{a}\|f\|^2
 \qquad(f\perp\Omega_{\beta,L}).
\end{equation}
\end{corollary}\begin{proof}
The spectral bound \eqref{eq:ch5-transfer-gap} gives
\(\langle f,T_{\beta,L}f\rangle\le e^{-\kappa_d(\beta)}\|f\|^2\)
on the vacuum-orthogonal subspace.  Substitute this inequality into
\eqref{eq:ch5-transfer-form}.
\end{proof}\begin{corollary}[Infinite-volume fixed-cutoff transfer gap]
\label{cor:ch5-infinite-volume-gap}
At fixed \(a>0\) and \(0<\beta\in\mathcal D_d\), the infinite-volume transfer contraction of \cref{prop:ch5-infinite-volume-OS} satisfies
\begin{equation}
\label{eq:ch5-infinite-volume-transfer-spectrum}
 \operatorname{spec}(T_{a,\beta})
 \subset
 \{1\}\cup[0,e^{-\kappa_d(\beta)}],
\end{equation}
and the eigenspace at \(1\) is one-dimensional.  On the finite-energy subspace
\begin{equation}
\label{eq:ch5-finite-energy-subspace}
 \mathscr H_{a,\beta}^{\mathrm{fin}}
 =
 \mathbf1_{(0,1]}(T_{a,\beta})\mathscr H_{a,\beta},
\end{equation}
the spectral operator
\begin{equation}
\label{eq:ch5-infinite-H}
 H_{a,\beta}=-a^{-1}\log T_{a,\beta}
\end{equation}
is nonnegative and satisfies
\begin{equation}
\label{eq:ch5-infinite-volume-gap}
 \operatorname{spec}(H_{a,\beta})
 \subset
 \{0\}\cup[\kappa_d(\beta)/a,\infty).
\end{equation}
If \(T_{a,\beta}\) is injective, as in the standard strictly positive Wilson transfer realization, then
\(\mathscr H_{a,\beta}^{\mathrm{fin}}=\mathscr H_{a,\beta}\).
\end{corollary}\begin{proof}
By \cref{prop:ch5-infinite-volume-OS}, the infinite-volume state has a nonnegative transfer contraction and a dense set of local positive-time cylinder vectors. For centered Peter-Weyl cylinders their reflected translates have temporal separation at least $n$ minus a fixed support-dependent constant. The infinite-volume clustering bound thus gives
\eqref{eq:ch5-transfer-moments} for every centered vector in that dense local set.  By \cref{lem:ch5-moment-support}, the transfer spectral measure of every such vector is supported in
\([0,e^{-\kappa_d(\beta)}]\).  Continuity of spectral projections and density imply that the spectral projection of \(T_{a,\beta}\) on
\((e^{-\kappa_d(\beta)},1)\) vanishes on the vacuum-orthogonal space.  This proves \eqref{eq:ch5-infinite-volume-transfer-spectrum}. If a vector orthogonal to the vacuum belonged to the eigenspace at \(1\), its spectral measure would be concentrated at \(1\), contradicting the support conclusion on the dense centered core.  Thus the eigenvalue \(1\) is simple.  On the reducing subspace \(\mathscr H_{a,\beta}^{\mathrm{fin}}\), the transfer operator has no zero spectral projection, so the unbounded spectral calculus defines \(-a^{-1}\log T_{a,\beta}\).  Applying the decreasing map \(\lambda\mapsto-a^{-1}\log\lambda\) to \eqref{eq:ch5-infinite-volume-transfer-spectrum} gives \eqref{eq:ch5-infinite-volume-gap}.
\end{proof}
This section is logically separate from the mass-gap theorem. Cao, Nissim and Sheffield expand the proven area-law regime for \(U(N)\) lattice Yang-Mills theory \cite{CaoNissimSheffieldExpanded2025}; their dynamical approach proves Wilson's area law in the 't~Hooft regime for \(U(N)\), \(SU(N)\), and the even orthogonal groups with nontrivial center \cite{CaoNissimSheffieldDynamical2025}. Those confinement results are distinct from the physical transfer-Hamiltonian gap. The estimate here retains its explicit polymer domain and area-plus-perimeter form.  Assume
$G=SU(N)$ with $N\ge2$ and take \(\varrho\) to be the defining representation.  Each irreducible representation \(\lambda\) has an \(N\)-ality
\(k(\lambda)\in\mathbb Z_N\), characterized by
\begin{equation}
 \rho_\lambda(zg)=z^{k(\lambda)}\rho_\lambda(g),
 \qquad z\in Z(SU(N)).
\end{equation}
For an oriented closed lattice loop \(C\), set
\begin{equation}
\label{eq:ch5-Wilson-loop}
 W(C)=\frac1N\operatorname{Tr}
 \prod_{e\in C}U_e^{\varepsilon_C(e)}.
\end{equation}\Dtopic{technical.17}{Center flux and Wilson loops}
\begin{definition}[Center-flux area]
\label{def:ch5-center-area}
For a \(\mathbb Z_N\)-valued plaquette \(2\)-chain \(q\), define
\begin{equation}
 (\partial q)(e)
 =\sum_{p\ni e}\varepsilon(p,e)q(p).
\end{equation}
Here $\varepsilon(p,e)$ is the sum of signed incidences of $e$ in the oriented plaquette boundary. Let $j_C(e)$ be the sum of signed traversals of $e$ along $C$ modulo $N$, counting repetitions.  Define
\begin{equation}
\label{eq:ch5-center-area}
 A_N(C)
 =
 \min\left\{
  |\operatorname{supp}q|:\partial q=-j_C
 \right\}.
\end{equation}
Set $A_N(C)=+\infty$ if the set is empty. For $\kappa>0$ the corresponding exponential area factor is zero.
\end{definition}\begin{lemma}[Center selection rule]
\label{lem:ch5-center-selection}
In the character expansion of
\(Z_\Lambda(\beta)\langle W(C)\rangle_{\Lambda,\beta}\), a term can have nonzero Haar integral only if
\begin{equation}
\label{eq:ch5-center-conservation}
 \sum_{p\ni e}\varepsilon(p,e)k(\lambda_p)+j_C(e)=0
 \quad\text{in }\mathbb Z_N
\end{equation}
for every bond \(e\).  Thus the support of nonzero \(N\)-ality plaquettes has cardinality at least \(A_N(C)\).
\end{lemma}\begin{proof}
Multiply one link variable \(U_e\) by an arbitrary center element \(z\).  Haar measure is unchanged.  The loop contributes
\(z^{j_C(e)}\), and each adjacent plaquette character contributes
\(z^{\varepsilon(p,e)k(\lambda_p)}\).  A nontrivial total phase would force the integral to vanish.  This proves
\eqref{eq:ch5-center-conservation}.  The plaquette \(2\)-chain
\(q(p)=k(\lambda_p)\) then satisfies \(\partial q=-j_C\), giving the area bound.
\end{proof}\begin{theorem}[Strong-coupling area-plus-perimeter law]
\label{thm:ch5-area-law}
\label{thm:area-law}
For \(\beta\in\mathcal D_d\),
\begin{equation}
\label{eq:ch5-area-law}
 |\langle W(C)\rangle_{\Lambda,\beta}|
 \le
 \exp\left\{
  -\kappa_d(\beta)A_N(C)
  +\tau_\beta|C|
 \right\},
\end{equation}
where
\begin{equation}
\label{eq:ch5-tau}
 \tau_\beta=4(d-1)S_\beta+2.
\end{equation}
The constants are independent of the volume and of the loop. In particular the expectation vanishes if no filling exists. At $\beta=0$ it vanishes whenever $A_N(C)\ne0$.
\end{theorem}\begin{proof}
If no filling exists the selection rule kills every term. At $\beta=0$ only the zero plaquette chain contributes, so the selection rule forces $j_C=0$, equivalently $A_N(C)=0$, for a nonzero expectation. In this case use $|W(C)|\le1$ and $\tau_0=2$. Now take $\beta>0$ and finite area. Expand the numerator and divide by the vacuum polymer partition function.  Vacuum clusters disjoint from the loop cancel.  By
\cref{lem:ch5-center-selection}, every surviving loop-connected structure has total plaquette size at least \(A_N(C)\).  Comparing original and weighted activities gives the factor
\(e^{-\kappa_d(\beta)A_N(C)}\).  \begingroup{}Let \(\sigma_C\) be the fixed external loop root and again put
\begin{equation}
 \zeta_{\beta,\kappa}(X)
 =e^{\kappa_d(\beta)|X|}\vartheta(\beta)^{|X|}.
\end{equation}
The character estimate used in Lemma~\ref{lem:ch5-marked-activity}, now with the normalized Wilson trace of modulus at most one, gives for every finite loop-incident family \(\boldsymbol X=(X_1,\ldots,X_s)\)
\begin{equation}
 e^{\kappa_d(\beta)\sum_i|X_i|}
 |z_\beta^C(\boldsymbol X)|
 \le \prod_i\zeta_{\beta,\kappa}(X_i),
 \label{eq:ch5-loop-family-domination}
\end{equation}
with every ordinary polymer counted once.  The ordinary weighted activity satisfies
\begin{equation}
 |z_{\beta,\kappa}(X)|\le\zeta_{\beta,\kappa}(X),
\end{equation}
so the complete-family and activity bounds of Lemma~\ref{lem:ch5-fixed-external-root} hold with \(u_{\sigma_C}=\zeta_{\beta,\kappa}\).  The source-majorant estimate \eqref{eq:ch5-source-majorant-animal-count} and the collar estimate give
\begin{equation}
 \mathfrak b_{\sigma_C}\le L_C:=2(d-1)S_\beta|C|.
\end{equation}
The incidence M\"obius estimate doubles this mass.  Choose the fixed-loop budget
\begin{equation}
 b_{\sigma_C}=2L_C+2|C|.
 \label{eq:ch5-loop-root-budget}
\end{equation}
The normalized trace has modulus at most one.  If a term in \(\widehat W_C^{(\kappa)}(\boldsymbol A)\) is nonzero, it contains a nonzero raw loop coefficient \(W_C^{(\kappa)}(\boldsymbol B)\) for some \(\boldsymbol B\subseteq\boldsymbol A\).  The center-selection rule gives
\begin{equation}
 \sum_{X\in\boldsymbol A}|X|
 \ge\sum_{X\in\boldsymbol B}|X|
 \ge A_N(C).
\end{equation}
The series \(Q_\kappa(\boldsymbol A)\) only adds ordinary-polymer occurrences of nonnegative total size, so division by the vacuum partition series cannot create a coefficient below degree \(A_N(C)\).  Lemma~\ref{lem:ch5-fixed-external-root} and the center-selection factor then give
\begin{equation}
 |\langle W(C)\rangle_{\Lambda,\beta}|
 \le\exp\!\left\{-\kappa_d(\beta)A_N(C)
 +[4(d-1)S_\beta+2]|C|\right\},
\end{equation}
which is \eqref{eq:ch5-area-law}.  The term \(2|C|\) is a deliberate enlargement of the fixed-loop budget, whereas the factor two multiplying \(L_C\) is the explicit worst-case incidence M\"obius loss; neither changes the ordinary-polymer Koteck\'y-Preiss criterion.\endgroup{}
\end{proof}\begin{remark}
For a planar rectangle in a simply connected box, \(A_N(C)\) equals the number of plaquettes in the rectangle.  For nontrivial topology or self-intersections, the center-flux area is the invariant quantity directly forced by Haar integration.  Replacing it by another geometric area requires a separate topological argument.
\end{remark} 
The gap \eqref{eq:ch5-Hamiltonian-gap} is a genuine operator gap, common to the full vacuum-orthogonal physical sector and uniform in the spatial volume.  Its dimensionless transfer exponent is \(\kappa_d(\beta)\), whereas its physical energy is \(\kappa_d(\beta)/a\).  Holding \(\beta\) in the fixed strong-coupling domain and sending \(a\downarrow0\) therefore does not produce a finite continuum mass.  The finite-cutoff theorem establishes a nonperturbative base regime and a coercive transfer-form inequality suitable for exact coarse graining.  A continuum proof must additionally construct an asymptotically free ultraviolet trajectory and show that a positive coercivity constant survives, in physical units, through all renormalization scales.  Strong-coupling analyticity alone does not provide that continuation.

\section{Gauge-invariant blocking and reflection positivity}
\label{ch:blocking}
\bookmark[level=1,dest=appendix.G]{Appendix G. Gauge-invariant blocking and reflection positivity}
\begingroup
\topic{guide.7}{The physical sector retained by a block transformation}
\sanchor{section.7}
A coarse observable can always be measured on the fine lattice by first blocking the gauge field. Whether it gives a physical state of the same norm depends on the reflection used to construct the Hilbert space. Equality of ordinary expectations alone does not establish this fact.

\sresult{theorem.7.11}{Theorem S7.11 (the reflected form under pushforward).}
Let $Q$ be a Borel block map which intertwines fine and coarse reflections and gauge transformations, with every coarse gauge transformation induced by a fine one. Pullback by $Q$ must preserve positive-time support. Let $\mu$ be gauge invariant and reflection positive. Then $\mu'=Q_*\mu$ has these properties, and for bounded positive-time coarse functions
\begin{equation}
 \int(\Theta'F)G\,d\mu'=\int\Theta(F\circ Q)(G\circ Q)\,d\mu .
\end{equation}
Indeed, reflection covariance moves $\Theta'$ across pullback. Setting $G=F$ gives positivity because $F\circ Q$ belongs to the fine positive-time algebra. Applying coarse gauge transformations under the same change of variables gives gauge invariance.

\sresult{theorem.7.20}{Theorem S7.20 (isometry on the reflected quotient).}
Form the physical Osterwalder-Schrader spaces from bounded gauge-invariant positive-time observables. The identity of reflected pairings implies that a coarse null vector pulls back to a fine null vector. Hence $J[F]=[F\circ Q]$ extends to an isometry $\mathcal H'\to\mathcal H$ and $J\Omega'=\Omega$, since the constant pulls back to the constant.

\sresult{theorem.7.21}{Theorem S7.21 (intertwining at equal physical time).}
Let $a$ and $ba$ be the fine and coarse time steps. Suppose that the time translations on configurations obey $Q\circ\tau^b=\tau'\circ Q$, and that they induce the transfer contractions $T,T'$ on the reflected spaces. Then $T^bJ=JT'$ and $J^*T^bJ=T'$. The first equality follows on cylinder classes by translating the pulled-back test. It extends by boundedness, and $J^*J=I$ gives the second equality.

\sresult{theorem.7.24}{Theorem S7.24 (forms at the same physical duration).}
Suppose $T$ is positive, self-adjoint and injective. Its compression $T'=J^*T^bJ$ is also positive and injective, since $\langle v,T'v\rangle=\|T^{b/2}Jv\|^2$. Put $H=-a^{-1}\log T$, $H'=-(ba)^{-1}\log T'$ and $\tau=ba$. Then
\begin{equation}
 \tau^{-1}\langle v,(I-T')v\rangle=\tau^{-1}\langle Jv,(I-T^b)Jv\rangle .
\end{equation}
If the fine vacuum is simple and its orthogonal complement has energy at least $m>0$, then $T^b$ on that complement is bounded above by $e^{-\tau m}I$. The isometry takes centered coarse vectors to centered fine vectors. The same transfer bound and, by the logarithm, the same lower Hamiltonian bound hold on the coarse complement.

\hypertarget{proof.rev.topic.4.1}{}\sresult{proposition.7.25}{Proposition S7.25 (spectral decomposition under exact blocking).}
The closed range $M=J\mathcal H'$ is invariant under the self-adjoint operator $T^b$, so its orthogonal complement is invariant as well. The spectral calculus of $T^b$ respects the decomposition. In particular $H|_M$ is unitarily equivalent to $H'$ and $H$ splits as the direct sum of this restriction and $H|_{M^\perp}$. If $\ker H'=\mathbb C\Omega'$ and the latter summand has a strictly positive lower bound, then $\ker H=\mathbb C\Omega$ and
\begin{equation}
 m(H)=\min\{m(H'),\inf\operatorname{spec}(H|_{M^\perp})\},
\end{equation}
with lower edge $+\infty$ for an absent summand.

Suppose in addition that reflection fixes the time-zero slice and that the coarse time-zero configuration depends only on the fine time-zero configuration. For a bounded coarse gauge-invariant function $g$ on that slice, set $h=g\circ Q$ and $d=(\|h\|_\infty^2-|h|^2)^{1/2}$. Reflection fixes the slice, so in the reflected norm
\begin{equation}
 \|h\|_\infty^2\|[F]\|^2-\|[hF]\|^2=\|[dF]\|^2\geq0 .
\end{equation}
Time-zero multiplication $M_h$ is thus well defined on the quotient, with adjoint $M_{\bar h}$. Both preserve $M$, by $M_hJ[F']=J[gF']$. Since $T=(T^b)^{1/b}$ also preserves $M$, the cyclic subspace of $\Omega$ generated by these coarse multipliers and $T$ lies in $M$. \emph{If that cyclic subspace is dense in the fine physical space}, $J$ is onto. Conversely, a measure-preserving bijection $s$ preserving the positive-time algebra and commuting with translations and reflection gives a unitary $U_s$. If $Q\circ s=Q$, then $U_s$ fixes $M$ pointwise. Any nontrivial action on the physical Hilbert space then exhibits a proper retained range.

\topic{guide.8}{Transfers compared in the reverse direction}
Let $T,T'$ be positive injective self-adjoint contractions and let $J$ be an isometry taking the unit vacuum of $T'$ to the unit vacuum of $T^b$. Introduce the compression and cross terms

\begin{equation*}
 \Pi_c=JJ^*,\qquad \Pi_e=I-\Pi_c,\qquad
 \epsilon=\|J^*T^bJ-T'\|,\qquad \delta=\|\Pi_cT^b\Pi_e\|. \tag{\stagdest{equation.7.91}S7.91}\label{proof.folio:equation.7.91}
\end{equation*}
They both vanish for the exact pullback of \sref{theorem.7.21}{S7.21}, even if $M^\perp$ is nonzero.

\sresult{theorem.7.29}{Theorem S7.29 (reverse comparison at one step).}
Assume a simple coarse vacuum with positive Hamiltonian threshold bounded below by $m'$, and let $\tau=ba$. Require
$\tau^{-1}\langle w,(I-T^b)w\rangle\geq\gamma\|w\|^2$ on $\Pi_e\mathcal H$, with $\gamma>0$.
Write $A=(1-e^{-\tau m'})/\tau-\epsilon/\tau$, $c=\delta/\tau$. For a centered vector $u=Jv+w$, one has $v=J^*u\perp\Omega'$, $w=\Pi_e u$, and
\begin{equation}
 \tau^{-1}\langle u,(I-T^b)u\rangle
 \geq A\|v\|^2-2c\|v\|\|w\|+\gamma\|w\|^2 .
\end{equation}
The compression discrepancy costs at most $\epsilon\|v\|^2/\tau$ and the off-diagonal term arises solely from $T^b$, since $Jv\perp w$. If $A>0$ and $c^2<A\gamma$, the smaller eigenvalue
$\lambda_{\rm rev}=(A+\gamma-\sqrt{(A-\gamma)^2+4c^2})/2$ is positive. The total centered form is bounded below by this number times $\|u\|^2$, and the fine vacuum is simple. On a nonzero centered space, injectivity implies $\tau\lambda_{\rm rev}<1$. Monotonicity of $E\mapsto(1-e^{-\tau E})/\tau$ shows that $-\tau^{-1}\log(1-\tau\lambda_{\rm rev})\geq\lambda_{\rm rev}$ is a lower bound on the physical threshold. If $\Pi_e=0$, the retained bound $A$ alone suffices. A numerical lower bound on an empty sector is then unnecessary.

\sresult{corollary.7.30}{Corollary S7.30 (successive reverse comparisons).}
Number scales from fine to coarse, $a_{k+1}=b_ka_k$. Given a certified positive lower bound $g_{k+1}$ on the centered coarse one-step form, define

\begin{equation*}
 \beta_k^{\rm rev}=\epsilon_k/a_{k+1},\qquad A_k=g_{k+1}-\beta_k^{\rm rev},\qquad c_k=\delta_k/a_{k+1}.\tag{\stagdest{equation.8.115}S8.115}\label{proof.folio:equation.8.115}
\end{equation*}
Use the smaller eigenvalue $\lambda_k$ of the matrix with diagonal $(A_k,\gamma_k)$ and off-diagonal $-c_k$. The physical energy and fine one-step certificate furnished by the preceding theorem are
\begin{equation}
 \mu_k=-a_{k+1}^{-1}\log(1-a_{k+1}\lambda_k),\qquad
 g_k=\frac{1-(1-a_{k+1}\lambda_k)^{1/b_k}}{a_k}.
\end{equation}
The formula applies along a chain with nonzero physical vacuum complement and admissible certificates as in S7.29. A zero discarded space uses $\gamma_k=g_{k+1}$ in the scalar formula. When $\gamma_k\geq g_{k+1}$ and $A_k>0$, put

\begin{equation*}
 \eta_k=\frac{c_k}{\sqrt{A_k\gamma_k}}<1,\qquad r_k=1-\eta_k.\tag{\stagdest{equation.8.120}S8.120}\label{proof.folio:equation.8.120}
\end{equation*}
The elementary inequality $2\sqrt{A_k\gamma_k}\|v\|\|w\|\leq A_k\|v\|^2+\gamma_k\|w\|^2$ gives $\lambda_k\geq r_k A_k$. At a fixed positive energy the one-step transfer form increases as the time step decreases, so $g_k\geq\lambda_k$. Iteration gives
\begin{equation}
 g_0\geq\left(\prod_{k=0}^{K-1}r_k\right)g_K-
      \sum_{j=0}^{K-1}\beta_j^{\rm rev}\prod_{k=0}^{j}r_k .
\end{equation}
This explains the order of the products in \sref{equation.8.122}{(S8.122)}. With $\epsilon_k=\delta_k=0$, $r_k=1$ and $\gamma_k\geq g_{k+1}$, the exact physical energy certificate passes through the step without loss.

\sresult{lemma.7.31}{Lemma S7.31 (the single-slice comparison).}
Under the hypotheses of Lemma~\ref{lem:ch6-single-slice}, write $Z_n=q(Y_n)$ for the orbit of the spatial configuration and $\bar\nu$ for its law. Site reflection fixes $Z_0$, so $J_1 f=[f(Z_0)]$ extends isometrically to $L^2(\bar\nu)$ and takes $1$ to $\Omega$. For $n\geq1$,
\begin{equation}
 \langle J_1 f,T^nJ_1g\rangle
 =\mathbb E[\overline{f(Z_0)}g(Z_n)]
 =\langle f,P_ng\rangle_{\bar\nu},\qquad (P_ng)(Z_0)=\mathbb E[g(Z_n)\mid Z_0].
\end{equation}
Conditioning on $Y_0$ gives this identity before orbit averaging only if that conditional mean has an invariant version. The two-time law is symmetric by stationarity and reflection. $P_n$ is therefore a reversible Markov contraction, and $\langle f,P_nf\rangle=\|T^{n/2}J_1f\|^2$ shows that it is positive and injective. For $T'=P_b$, the compression in (S7.91) is exact by definition. The cross term requires a separate estimate because the slice range need not reduce $T^b$. No semigroup property for $P_n$ enters the argument.

\sresult{lemma.7.32}{Lemma S7.32 (monotonicity of the calibrated energies).}
If the terminal certificate is $g_K=(1-e^{-a_K\mu_K})/a_K$, then the smaller matrix eigenvalue obeys $\lambda_k\leq A_k\leq g_{k+1}$. Applying the increasing inverse of $E\mapsto (1-e^{-a_{k+1}E})/a_{k+1}$ gives $\mu_k\leq\mu_{k+1}$. Thus $g_k\leq\mu_k\leq\mu_K$ throughout the chain. This inequality is useful for checking that a proposed omitted-sector bound is numerically possible.

\topic{guide.9}{The effective action at finite volume}
\sresult{theorem.7.45}{Theorem S7.45 (conditional Wilson activity).}
For a straight-path block map of factor $b$, Haar measure disintegrates in the link variables into coarse links $V$ and independent Haar fibre variables $\xi$. On each disjoint block path, one replaces a fine link by the ordered product along the path. Haar invariance gives the product law in these coordinates. Write $w_\beta=c_\beta(1+r_\beta)$ for the one-plaquette weight with Haar mean $c_\beta$ and $\vartheta(\beta)=\|r_\beta\|_\infty$. Join fine plaquettes which share a fibre variable. At fixed $V$, integrate the product of the $r_\beta$ factors on each connected plaquette set $X$ to define $z_X(V)$. The exact unnormalized density is
\begin{equation}
 \overline W_\beta(V)=c_\beta^{|P_f|}
     \sum_{\Gamma\ {\rm compatible}}\prod_{X\in\Gamma}z_X(V),
 \qquad \|z_X\|_\infty\leq\vartheta(\beta)^{|X|}.
\end{equation}
Indeed, after expansion of the finite product, each set of selected plaquettes decomposes uniquely into connected components. Distinct components use disjoint fibre variables. The integrations thus factorize. The conditional integrals for all plaquette subsets are gauge invariant, reflection covariant, and continuous by integration over compact fibres. The gas uses the connected subsets. Each activity depends on its coarse shadow $\sigma(X)$, of size at most $s_{d,b}|X|$, where $s_{d,b}$ bounds the coarse links read by one plaquette before integration, including a single nearby marker for an empty read set.

\sresult{theorem.7.46}{Theorem S7.46 (a strong-coupling locality domain).}
Let $D_{d,b}$ bound the degree of the fine dependency graph and $R_{d,b}$ the number of fine plaquettes whose shadows contain a given coarse cell. Put $\chi=1+\alpha s_{d,b}$ and $q=D_{d,b}^2\vartheta(\beta)e^\chi$. For $\alpha\geq0$, if $q<1$ and
$(D_{d,b}+1)\vartheta(\beta)e^\chi/(1-q)\leq1$, the induced interaction has exponential shadow norm
\begin{equation}
 \|\Psi\|_\alpha\leq R_{d,b}\frac{\vartheta(\beta)e^\chi}{1-q}
\end{equation}
apart from the additive normalization constant in the action. There are at most $D_{d,b}^{2(n-1)}$ connected sets of size $n$ through a marked plaquette, by a depth-first walk on a rooted spanning tree. Summing their activity weights $\|z_X\|_\infty e^{\alpha|\sigma(X)|+|X|}$ gives at most $\vartheta(\beta)e^\chi/(1-q)$. Polymers incompatible with $X$ meet its closed dependency neighborhood, which has at most $(D_{d,b}+1)|X|$ plaquettes. This is the convergent polymer criterion of \hyperref[thm:ch6-conditional-KP]{Theorem~\ref*{thm:ch6-conditional-KP}}; summing over the $R_{d,b}$ possible roots gives the displayed norm. The constants are independent of volume at fixed $d,b$. Continuity and $\vartheta(0)=0$ supply a nonempty interval at strong coupling. The weak-coupling Wilson trajectory requires a separate argument.

\endgroup
\Dtopic{full.7}{Blocking on configurations and on the physical space}
Renormalization begins with a loss of microscopic information, but an exact renormalization step is not an approximation.  It is the passage from a probability measure on fine fields to the marginal law of a prescribed family of coarse observables.  Exactness concerns equality of expectations after pullback, whereas locality concerns the representability of the resulting marginal by a quantitatively summable interaction.  The first property is measure theoretic once the coarse variables are fixed.  The second is a substantive theorem and may fail even for familiar position-space transformations; rigorous examples of non-Gibbsian renormalized measures are given in \cite{GriffithsPearce1978,vanEnterFernandezSokal1993}.  The non-Gibbsian Ising-decimation examples of \cite{vanEnterFernandezSokal1993} retain site spins on a sublattice, whereas the present map forms ordered products of link variables; those examples do not determine quasilocality for this path-holonomy transformation.  Compactness of the gauge group, gauge covariance of the blocking map, and restriction to gauge-invariant observables do not by themselves rule out those pathologies.  We do not claim that the present blocking transformation is non-Gibbsian; rather, beyond the proved strong-coupling domain, all-scale quasilocal closure is not established here and is imposed as a model-dependent assumption in Hypotheses~\ref{hyp:rg-global} and~\ref{hyp:ch7-YM-one-step}.  This section separates the two issues and proves the structural statements needed for a single exact gauge-theory renormalization step.

The path-holonomy construction below is a concrete specialization of a Borel, gauge-covariant, reflection-covariant, support-preserving block map.  The measure-theoretic pushforward and Hilbert-space identities do not require independent single paths; they also apply to a specified averaged map when those properties and the translation intertwining are established.  For an overlapping map its reference measure is the pushforward of the fine reference measure, not automatically product Haar measure.  No equivariant polar projection or measurable selection at degenerate matrices is asserted here.  Its pushforward preserves reflection positivity because every positive-time coarse observable pulls back to a positive-time fine observable.  On the associated Hilbert spaces, pullback is an isometry and its adjoint is conditional expectation.  If one coarse time translation corresponds to an integral number of fine time translations, the coarse transfer operator is an exact compression of the corresponding power of the fine transfer operator.  This yields an identity of time-normalized Dirichlet forms and a precise replacement for informal spectral-interlacing arguments.

The geometric origin of block transformations lies in position-space renormalization \cite{Kadanoff1966,WilsonKogut1974}.  In lattice gauge theory, the construction must also respect the positivity structure of the Wilson measure and transfer matrix \cite{r11,r12}.  The final part of the section constructs the exact one-step effective interaction in a conditional polymer domain.  The proof uses the abstract cluster theorem of Koteck\'y and Preiss \cite{r55} and the tree-graph technology summarized in \cite{Brydges1986,r13}.  It proves a genuinely local effective action at strong coupling but does not assert all-scale closure in the continuum scaling regime.  That later problem requires scale-dependent norms, relevant-coordinate extraction, large-field estimates, and the nonlinear machinery initiated in the gauge-theory renormalization programme of Balaban \cite{r15,r27}.

Let \(G\) be a compact group with normalized Haar probability measure \(dg\).  A finite oriented graph is a quadruple
\begin{equation}
 \mathbb L=(\Lambda,\mathcal E,s,t),
 \label{eq:ch6-oriented-graph}
\end{equation}
where \(\Lambda\) and \(\mathcal E\) are finite sets, \(s,t:\mathcal E\to\Lambda\) are the source and target maps, and \(e\mapsto\bar e\) is a fixed-point-free involution satisfying
\begin{equation}
 s(\bar e)=t(e),
 \qquad
 t(\bar e)=s(e).
 \label{eq:ch6-edge-reversal}
\end{equation}
Choose a positive orientation \(\mathcal E^{\mathrm o}\subset\mathcal E\) containing exactly one of \(e,\bar e\) for each unoriented edge.

\Dtopic{technical.18}{Gauge-covariant blocking and reflection positivity}
\begin{definition}[Lattice gauge configuration and gauge action]
\label{def:ch6-gauge-configuration}
The configuration space on \(\mathbb L\) is
\begin{equation}
 \mathscr A_{\mathbb L}
 =\left\{U:\mathcal E\to G:U_{\bar e}=U_e^{-1}\right\}
 \cong G^{\mathcal E^{\mathrm o}}.
 \label{eq:ch6-configuration-space}
\end{equation}
The gauge group is \(\mathcal G_{\mathbb L}=G^\Lambda\).  It acts by
\begin{equation}
 (g\cdot U)_e
 =g_{s(e)}U_eg_{t(e)}^{-1},
 \qquad g\in\mathcal G_{\mathbb L}.
 \label{eq:ch6-gauge-action}
\end{equation}
The product Haar measure on \(G^{\mathcal E^{\mathrm o}}\) is denoted by \(m_{\mathbb L}\).
\end{definition}

The definition is independent of the chosen positive orientation.  Replacing an integration variable \(U_e\) by \(U_e^{-1}\) preserves Haar measure, and \eqref{eq:ch6-edge-reversal} reconstructs the value on the reversed edge.

\begin{definition}[Reflection of a finite graph]
\label{def:ch6-reflected-graph}
A reflection of \(\mathbb L\) is a pair of involutions, both denoted by \(\theta\), on \(\Lambda\) and \(\mathcal E\) such that
\begin{equation}
 s(\theta e)=\theta s(e),
 \qquad
 t(\theta e)=\theta t(e),
 \qquad
 \theta\bar e=\overline{\theta e}.
 \label{eq:ch6-reflection-compatibility}
\end{equation}
A reflected graph is supplied with a decomposition
\begin{equation}
 \mathcal E=\mathcal E_+\cup\mathcal E_0\cup\mathcal E_-,
 \qquad
 \theta\mathcal E_+=\mathcal E_-,
 \qquad
 \theta\mathcal E_0=\mathcal E_0,
 \label{eq:ch6-edge-half-decomposition}
\end{equation}
where the three sets are closed under edge reversal.  For site reflection, the positive sigma-algebra \(\mathscr F_+\) is generated by \(U_e\) with \(e\in\mathcal E_+\cup\mathcal E_0\). For link reflection, it is generated by those variables with \(e\in\mathcal E_+\cup\mathcal E_0\) for which \(\theta e\ne\bar e\). The same convention defines the coarse positive sigma-algebra \(\mathscr F'_+\).  Reflection acts on configurations and bounded measurable functions by
\begin{equation}
 (\theta U)_e=U_{\theta e},
 \qquad
 (\Theta F)(U)=\overline{F(\theta U)}.
 \label{eq:ch6-configuration-reflection}
\end{equation}
\end{definition}

\begin{definition}[Reflection positivity]
\label{def:ch6-reflection-positivity}
A Borel probability measure \(\mu\) on \(\mathscr A_{\mathbb L}\) is reflection positive if it is reflection invariant and
\begin{equation}
 \int_{\mathscr A_{\mathbb L}}(\Theta F)(U)F(U)\,\mu(dU)\ge0
 \label{eq:ch6-reflection-positive-form}
\end{equation}
for every bounded \(\mathscr F_+\)-measurable function \(F\). For link reflection the test algebra in this definition is generated only by positive-side links not reversed by \(\theta\); the preceding boundary-inclusive convention applies to site reflection.
\end{definition}

This formulation covers site reflection, with \(\mathcal E_0\) the edges fixed by the reflection. For a link reflection the edges reversed by \(\theta\) must be excluded from the generators of \(\mathscr F_+\), as in Lemma~\ref{lem:periodic-torus-rp}.  For Wilson lattice gauge theory, the required positive boundary factorization and transfer construction are classical \cite{r11,r12}.

Let \(\mathbb L'=(\Lambda',E_{\mathrm c},s',t')\) be a second finite reflected oriented graph.  A path in \(\mathbb L\) is an ordered tuple \(\gamma=(e_1,\ldots,e_r)\) satisfying \(t(e_j)=s(e_{j+1})\).  Its reversal and holonomy are
\begin{equation}
 \bar\gamma=(\bar e_r,\ldots,\bar e_1),
 \qquad
 U(\gamma)=U_{e_1}\cdots U_{e_r}.
 \label{eq:ch6-path-holonomy}
\end{equation}

\begin{definition}[Admissible block-path system]
\label{def:ch6-admissible-path-system}
An admissible block-path system from \(\mathbb L\) to \(\mathbb L'\) consists of an injective vertex map \(\iota:\Lambda'\to\Lambda\) and, for every \(e'\in E_{\mathrm c}\), a path \(\gamma_{e'}\) from \(\iota s'(e')\) to \(\iota t'(e')\), subject to
\begin{equation}
 \gamma_{\bar e'}=\bar\gamma_{e'},
 \qquad
 \gamma_{\theta e'}=\theta\gamma_{e'},
 \qquad
 \iota\theta=\theta\iota.
 \label{eq:ch6-path-system-covariance}
\end{equation}
The system is support preserving when \(Q^{-1}(\mathscr F'_+)\subseteq\mathscr F_+\), where \(Q\) is its path-holonomy map. A sufficient geometric condition is that every path for a link variable generating \(\mathscr F'_+\) uses only links whose variables generate \(\mathscr F_+\).  It is independent if, for the edges in a positive orientation \(E_{\mathrm c}^{\mathrm o}\), every path is simple in the underlying unoriented graph and two distinct paths use disjoint unoriented fine edges.  Paths may meet at vertices.
\end{definition}

\begin{definition}[Path-holonomy block map]
\label{def:ch6-path-block-map}
The block map associated with an admissible path system is
\begin{equation}
 Q:\mathscr A_{\mathbb L}\longrightarrow\mathscr A_{\mathbb L'},
 \qquad
 (QU)_{e'}=U(\gamma_{e'}).
 \label{eq:ch6-path-block-map}
\end{equation}
For \(g\in\mathcal G_{\mathbb L}\), its restriction to coarse vertices is
\begin{equation}
 (r_\iota g)_{x'}=g_{\iota x'},
 \qquad x'\in\Lambda'.
 \label{eq:ch6-restricted-gauge-map}
\end{equation}
\end{definition}

\begin{theorem}[Geometry of path-holonomy blocking]
\label{thm:ch6-path-block-geometry}
The map \(Q\) is continuous and satisfies
\begin{equation}
 Q(g\cdot U)=(r_\iota g)\cdot QU,
 \qquad
 Q(\theta U)=\theta QU.
 \label{eq:ch6-block-covariances}
\end{equation}
If the path system is support preserving, every bounded positive-time function on \(\mathscr A_{\mathbb L'}\) pulls back to a bounded positive-time function on \(\mathscr A_{\mathbb L}\).
\end{theorem}

\begin{proof}
Continuity follows because every component of \(Q\) is a finite composition of coordinate projections, multiplication, and inversion on the compact group.  If \(\gamma_{e'}=(e_1,\ldots,e_r)\), the intermediate gauge factors telescope:
\begin{align}
 (g\cdot U)(\gamma_{e'})
 &=\prod_{j=1}^r g_{s(e_j)}U_{e_j}g_{t(e_j)}^{-1} \\
 &=g_{\iota s'(e')}U(\gamma_{e'})g_{\iota t'(e')}^{-1}.
 \label{eq:ch6-gauge-telescoping}
\end{align}
This proves gauge covariance.  Reflection covariance follows from
\begin{equation}
 (\theta U)(\gamma_{e'})
 =U(\theta\gamma_{e'})
 =U(\gamma_{\theta e'}).
 \label{eq:ch6-reflection-holonomy}
\end{equation}
Support preservation makes the pullback of every bounded \(\mathscr F'_+\)-measurable function \(\mathscr F_+\)-measurable. Under the stated geometric sufficient condition, each coarse generating holonomy depends only on generators of the fine positive sigma-algebra, which proves this measurability directly.
\end{proof}

\begin{example}[Straight-path blocking]
\label{ex:ch6-straight-blocking}
Let the fine vertices form a periodic hypercubic lattice with side lengths divisible by an integer \(b\ge2\), and let the coarse vertices be those whose coordinates are multiples of \(b\).  Represent the coarse edge from \(x\) to \(x+b\widehat\mu\) by the straight path of \(b\) consecutive fine edges in the \(\mu\)-direction.  If the planes fixed by the reflection are coarse time slices, the path system satisfies \eqref{eq:ch6-path-system-covariance}, is support preserving, and is independent.  For a periodic temporal reflection both fixed planes must be coarse time slices, so the number of coarse temporal slices is even. Thus coarse links are defined without projecting a matrix average back to \(G\).
\end{example} 
A Markov kernel from a compact measurable space \(\Omega\) to another \(\Omega'\) is a map \(K:\Omega\times\mathscr B(\Omega')\to[0,1]\) such that \(A\mapsto K(U,A)\) is a probability measure and \(U\mapsto K(U,A)\) is measurable.  Its action on bounded functions and probability measures is
\begin{equation}
 (KF)(U)=\int_{\Omega'}F(V)K(U,dV),
 \qquad
 (\mu K)(A)=\int_\Omega K(U,A)\mu(dU).
 \label{eq:ch6-Markov-kernel-actions}
\end{equation}

\begin{theorem}[Exact deterministic coarse-graining kernel]
\label{thm:block-kernel}
Let \(Q:\mathscr A_{\mathbb L}\to\mathscr A_{\mathbb L'}\) be Borel measurable, with every coarse-link coordinate depending on a specified finite set of fine links.  Assume gauge and reflection covariance as in \eqref{eq:ch6-block-covariances}.  These conditions hold in particular for an admissible path system.  Then
\begin{equation}
 K_Q(U,A)=\mathbf1_A(QU)
 \label{eq:ch6-deterministic-kernel}
\end{equation}
defines a stochastic kernel with finite-block dependence.  It is gauge and reflection covariant in the sense that
\begin{equation}
 K_Q(g\cdot U,(r_\iota g)\cdot A)=K_Q(U,A),
 \qquad
 K_Q(\theta U,\theta A)=K_Q(U,A).
 \label{eq:ch6-kernel-covariance}
\end{equation}
For every Borel probability measure \(\mu\) on \(\mathscr A_{\mathbb L}\),
\begin{equation}
 \mu'\equiv\mu K_Q=Q_*\mu,
 \label{eq:ch6-exact-pushforward}
\end{equation}
and every bounded measurable coarse observable \(F\) satisfies
\begin{equation}
 \int_{\mathscr A_{\mathbb L'}}F(V)\,\mu'(dV)
 =\int_{\mathscr A_{\mathbb L}}F(QU)\,\mu(dU).
 \label{eq:ch6-exact-observable-identity}
\end{equation}
\end{theorem}

\begin{proof}
For each \(U\), \(K_Q(U,\cdot)\) is the Dirac probability measure at \(QU\), and measurability follows from Borel measurability of \(Q\).  Finite-block dependence is the stated coordinate-support condition.  The covariance identities follow from \eqref{eq:ch6-block-covariances}.  Equations \eqref{eq:ch6-exact-pushforward} and \eqref{eq:ch6-exact-observable-identity} are the defining identities of the pushforward measure.
\end{proof}

\begin{proposition}[Gauge invariance under exact pushforward]
\label{prop:ch6-gauge-pushforward}
Let \(Q\) be Borel measurable and gauge covariant under the restriction map \(r_\iota\) in \eqref{eq:ch6-restricted-gauge-map}.  If \(\mu\) is invariant under \(\mathcal G_{\mathbb L}\), then \(Q_*\mu\) is invariant under the full coarse gauge group \(\mathcal G_{\mathbb L'}\).
\end{proposition}

\begin{proof}
Every coarse gauge transformation \(h\in G^{\Lambda'}\) extends to a fine transformation \(g\in G^\Lambda\) satisfying \(r_\iota g=h\): assign the prescribed values on \(\iota(\Lambda')\) and arbitrary values on the remaining vertices.  For every bounded measurable \(F\),
\begin{align}
 \int F(h\cdot V)\,(Q_*\mu)(dV)
 &=\int F(h\cdot QU)\,\mu(dU) \\
 &=\int F(Q(g\cdot U))\,\mu(dU) \\
 &=\int F(QU)\,\mu(dU),
 \label{eq:ch6-gauge-pushforward-proof}
\end{align}
where the last equality uses gauge invariance of \(\mu\).
\end{proof}

\begin{proposition}[Reflection positivity under support-preserving pushforward]
\label{prop:rp-pushforward}
Let \(\mu\) be reflection positive on \(\mathscr A_{\mathbb L}\), and let \(Q:\mathscr A_{\mathbb L}\to\mathscr A_{\mathbb L'}\) be measurable, reflection covariant, and support preserving.  Then \(Q_*\mu\) is reflection positive on \(\mathscr A_{\mathbb L'}\).
\end{proposition}

\begin{proof}
Reflection covariance gives
\begin{equation}
 (\Theta'F)(QU)
 =\overline{F(\theta QU)}
 =\overline{F(Q\theta U)}
 =\Theta(F\circ Q)(U).
 \label{eq:ch6-reflection-pullback}
\end{equation}
If \(F\) is positive-time measurable on the coarse space, support preservation makes \(F\circ Q\) positive-time measurable on the fine space.  Therefore
\begin{align}
 \int(\Theta'F)(V)F(V)\,(Q_*\mu)(dV)
 &=\int\Theta(F\circ Q)(U)(F\circ Q)(U)\,\mu(dU) \\
 &\ge0.
 \label{eq:ch6-rp-pushforward-proof}
\end{align}
Reflection invariance of the pushforward follows from reflection invariance of \(\mu\) and covariance of \(Q\).
\end{proof}

\begin{theorem}[Preservation of the Osterwalder-Schrader form]
\label{thm:block-rp}
Let \(\mu\) be gauge invariant and reflection positive, and let \(Q\) be Borel measurable, gauge covariant under \(r_\iota\), reflection covariant, and support preserving.  The exact coarse measure \(\mu'=Q_*\mu\) is gauge invariant and reflection positive.  For all bounded positive-time coarse functions \(F,G\),
\begin{equation}
 \int(\Theta'F)G\,d\mu'
 =\int\Theta(F\circ Q)(G\circ Q)\,d\mu.
 \label{eq:ch6-exact-OS-identity}
\end{equation}
\end{theorem}

\begin{proof}
Gauge invariance follows from \cref{prop:ch6-gauge-pushforward}, and reflection positivity follows from \cref{prop:rp-pushforward}.  Equation \eqref{eq:ch6-exact-OS-identity} is the pushforward identity combined with \eqref{eq:ch6-reflection-pullback}.
\end{proof}

The deterministic kernel is sufficient for the exact renormalization step.  A stochastic kernel is equally admissible when its positivity is supplied by an exact dilation rather than inferred from pointwise nonnegativity.

\begin{lemma}[Products of reflection-positive spaces]
\label{lem:ch6-product-rp}
Let \((\Omega_1,\mu_1,\Theta_1)\) and \((\Omega_2,\mu_2,\Theta_2)\) be reflection-positive probability spaces.  Equip the product with product reflection and product positive-time sigma-algebra.  Then \(\mu_1\otimes\mu_2\) is reflection positive.
\end{lemma}

\begin{proof}
First let
\begin{equation}
 F(x,y)=\sum_{j=1}^n f_j(x)g_j(y)
 \label{eq:ch6-tensor-function}
\end{equation}
with positive-time measurable square-integrable factors.  Put
\begin{equation}
 A_{ij}=\int(\Theta_1f_i)f_j\,d\mu_1,
 \qquad
 B_{ij}=\int(\Theta_2g_i)g_j\,d\mu_2.
 \label{eq:ch6-Gram-matrices}
\end{equation}
Reflection positivity says that \(A\) and \(B\) are positive semidefinite.  By the Schur product theorem, \(A\circ B\) is positive semidefinite.  Fubini's theorem gives
\begin{equation}
 \int(\Theta F)F\,d(\mu_1\otimes\mu_2)
 =\sum_{i,j=1}^nA_{ij}B_{ij}
 =\langle\mathbf1,(A\circ B)\mathbf1\rangle_{\mathbb C^n}\ge0.
 \label{eq:ch6-product-rp-finite}
\end{equation}
Finite sums of product functions are dense in the \(L^2\)-space of the product positive-time sigma-algebra.  The OS quadratic form is continuous in \(L^2\) by Cauchy-Schwarz and invariance of reflection, so the inequality extends to every bounded positive-time function.
\end{proof}

\begin{definition}[Reflection-positive dilation]
\label{def:ch6-rp-dilation}
A Markov kernel \(K\) from \(\Omega\) to \(\Omega'\) has a reflection-positive dilation if there exist a reflection-positive auxiliary probability space \((\Xi,\rho,\Theta_\Xi)\) and a measurable support-preserving reflection-covariant map
\begin{equation}
 \widetilde Q:\Omega\times\Xi\longrightarrow\Omega'
 \label{eq:ch6-dilated-map}
\end{equation}
such that
\begin{equation}
 K(U,A)=\int_\Xi\mathbf1_A(\widetilde Q(U,\xi))\,\rho(d\xi).
 \label{eq:ch6-dilated-kernel}
\end{equation}
\end{definition}

\begin{corollary}[Stochastic blocking through an exact dilation]
\label{cor:ch6-stochastic-rp}
If \(\mu\) is reflection positive and \(K\) admits a reflection-positive dilation, then \(\mu K\) is reflection positive.
\end{corollary}

\begin{proof}
By \cref{lem:ch6-product-rp}, \(\mu\otimes\rho\) is reflection positive.  The measure \(\mu K\) is the pushforward of \(\mu\otimes\rho\) under \(\widetilde Q\), so \cref{prop:rp-pushforward} applies.
\end{proof} 
The exact pushforward exists for every admissible path system.  Under the independent-path condition, it also possesses a transparent density with respect to coarse product Haar measure.

\Dtopic{technical.19}{Effective actions and the retained physical Hilbert space}
\begin{lemma}[Haar factorization along a product coordinate]
\label{lem:ch6-Haar-product-coordinate}
For \(r\ge1\), define
\begin{equation}
 M_r:G^r\longrightarrow G\times G^{r-1},
 \qquad
 M_r(u_1,\ldots,u_r)
 =\bigl(u_1\cdots u_r,u_1,\ldots,u_{r-1}\bigr).
 \label{eq:ch6-product-coordinate-map}
\end{equation}
Then \(M_r\) is a homeomorphism and
\begin{equation}
 (M_r)_*(dg^{\otimes r})=dg\otimes dg^{\otimes(r-1)}.
 \label{eq:ch6-Haar-product-factorization}
\end{equation}
\end{lemma}

\begin{proof}
The inverse is
\begin{equation}
 M_r^{-1}(v,\xi_1,\ldots,\xi_{r-1})
 =\left(\xi_1,\ldots,\xi_{r-1},
   (\xi_1\cdots\xi_{r-1})^{-1}v\right),
 \label{eq:ch6-product-coordinate-inverse}
\end{equation}
so \(M_r\) is a homeomorphism.  If \(f\in C(G^r)\), Fubini's theorem and left invariance of Haar measure give
\begin{align}
 \int_{G^r}f(u_1,\ldots,u_r)\,du_1\cdots du_r
 &=\int_{G^{r-1}}\int_G
 f\left(\xi_1,\ldots,\xi_{r-1},
   (\xi_1\cdots\xi_{r-1})^{-1}v\right)
 \,dv\,d\xi_1\cdots d\xi_{r-1}.
 \label{eq:ch6-Haar-factorization-proof}
\end{align}
This is precisely \eqref{eq:ch6-Haar-product-factorization}.
\end{proof}

\begin{theorem}[Disintegration of product Haar measure]
\label{thm:ch6-Haar-disintegration}
Let the block-path system be independent.  There exist a compact fiber space \(\mathfrak F\), a probability measure \(d\xi\) on \(\mathfrak F\), and a homeomorphism
\begin{equation}
 \Phi:\mathscr A_{\mathbb L'}\times\mathfrak F
 \longrightarrow\mathscr A_{\mathbb L}
 \label{eq:ch6-global-disintegration-map}
\end{equation}
such that
\begin{equation}
 Q\Phi(V,\xi)=V
 \label{eq:ch6-disintegration-section}
\end{equation}
and
\begin{equation}
 \Phi_*(m_{\mathbb L'}\otimes d\xi)=m_{\mathbb L}.
 \label{eq:ch6-global-Haar-factorization}
\end{equation}
Consequently,
\begin{equation}
 Q_*m_{\mathbb L}=m_{\mathbb L'}.
 \label{eq:ch6-Haar-pushforward}
\end{equation}
\end{theorem}

\begin{proof}
Choose positive orientations of the fine and coarse edges.  Independence implies that the underlying unoriented fine edges used by distinct positively oriented coarse paths are disjoint.  The fine edge variables therefore split into the variables on each path and the complementary edge variables.  Apply \cref{lem:ch6-Haar-product-coordinate} to every path, taking its holonomy as the first coordinate.  The remaining \(r-1\) variables on each path, together with all complementary fine link variables, form the compact product space \(\mathfrak F\).  The product of the pathwise homeomorphisms and the identity on complementary edges is \(\Phi\).  Equation \eqref{eq:ch6-disintegration-section} is built into the first coordinate on each path.  Equation \eqref{eq:ch6-global-Haar-factorization} follows by multiplying the pathwise Haar factorizations and applying Fubini's theorem.  Marginalization over \(\mathfrak F\) gives \eqref{eq:ch6-Haar-pushforward}.
\end{proof}

\begin{theorem}[Exact finite-volume effective action]
\label{thm:ch6-exact-effective-action}
\begingroup{}
Let \(W:\mathscr A_{\mathbb L}\to(0,\infty)\) be continuous and let \(Q:\mathscr A_{\mathbb L}\to\mathscr A_{\mathbb L'}\) be Borel measurable.  Define
\begin{equation}
 Z=\int W(U)\,m_{\mathbb L}(dU),
 \qquad
 \mu(dU)=Z^{-1}W(U)m_{\mathbb L}(dU).
 \label{eq:ch6-fine-density}
\end{equation}
Put \(\rho_Q=Q_*m_{\mathbb L}\) and define the Radon-Nikodym density
\begin{equation}
 \overline W=\frac{dQ_*(Wm_{\mathbb L})}{d\rho_Q}.
 \label{eq:ch6-coarse-density}
\end{equation}
Then \(\overline W\) has a bounded positive version satisfying
\begin{equation}
 \min_{\mathscr A_{\mathbb L}}W\leq\overline W(V)
 \leq\max_{\mathscr A_{\mathbb L}}W
 \qquad\rho_Q\text{-almost everywhere},
\end{equation}
\begin{equation}
 Q_*\mu(dV)=Z^{-1}\overline W(V)\rho_Q(dV),
 \label{eq:ch6-coarse-density-measure}
\end{equation}
and
\begin{equation}
 S_{\mathrm{eff}}(V)=-\log\overline W(V)
 \label{eq:ch6-effective-action}
\end{equation}
is a bounded measurable effective action relative to \(\rho_Q\), determined \(\rho_Q\)-almost everywhere up to an additive constant by the normalized coarse measure and this reference measure.  If \(Q\) is gauge and reflection covariant and \(W\) is gauge invariant and reflection invariant, the density and action have the corresponding symmetries almost everywhere for each fixed transformation.  For an independent admissible path system, \(\rho_Q=m_{\mathbb L'}\), and the density has the continuous version
\begin{equation}
 \overline W(V)=\int_{\mathfrak F}W(\Phi(V,\xi))\,d\xi.
\end{equation}
In this specialization \(S_{\mathrm{eff}}\) is continuous and its symmetries hold everywhere.  For an arbitrary fine reference probability \(\rho\) in place of \(m_{\mathbb L}\), the density formula, uniqueness and bounds hold with \(Q_*\rho\) and the essential bounds on \(W\) relative to \(\rho\).  The symmetry conclusion holds for each of the above transformations that also preserves \(\rho\).
\endgroup{}
\end{theorem}

\begin{proof}
\begingroup{}
For every Borel set \(A\),
\begin{equation}
 (\min W)\rho_Q(A)\leq Q_*(Wm_{\mathbb L})(A)
 \leq(\max W)\rho_Q(A).
\end{equation}
The Radon-Nikodym theorem therefore gives the stated density and bounds.  For bounded measurable \(F\), its defining identity gives
\begin{align}
 \int F(V)\,(Q_*\mu)(dV)
 &=Z^{-1}\int F(QU)W(U)\,m_{\mathbb L}(dU) \\
 &=Z^{-1}\int F(V)\frac{dQ_*(Wm_{\mathbb L})}{d\rho_Q}(V)\,\rho_Q(dV) \\
 &=Z^{-1}\int F(V)\overline W(V)\,\rho_Q(dV).
 \label{eq:ch6-effective-density-proof}
\end{align}
This proves \eqref{eq:ch6-coarse-density-measure} and the bounded measurable action.  Under the covariance hypotheses both \(\rho_Q\) and \(Q_*(Wm_{\mathbb L})\) are invariant, so uniqueness of the Radon-Nikodym derivative gives the symmetry identity almost everywhere for each fixed transformation.  No common exceptional-set assertion for all transformations is needed.  For the independent-path specialization, Theorem~\ref{thm:ch6-Haar-disintegration} supplies the fiber formula and coarse Haar reference measure.  Uniform continuity of \(W\circ\Phi\) on the compact product makes that fiber integral continuous.  It is bounded below by \(\min W>0\); hence its logarithm is continuous.  The almost-everywhere symmetry identities then extend everywhere because coarse Haar measure has full support.  The argument for an arbitrary reference probability measure is the same Radon-Nikodym argument with essential bounds.
\endgroup{}
\end{proof}

The theorem proves exactness, not locality.  Even when the fine action and the block map are finite range, the logarithm of the marginal density may have long-range or discontinuous conditional interactions.  The theory of such pathologies is developed in \cite{GriffithsPearce1978,vanEnterFernandezSokal1993}.  Locality of \(S_{\mathrm{eff}}\) therefore requires an additional quantitative argument. 
The block map is a morphism of probability spaces.  Pullback is an isometry, and its adjoint is conditional expectation.  These facts provide the correct framework for spectral comparison across scales.

\begin{theorem}[Pullback isometry and conditional expectation]
\label{thm:ch6-L2-pullback}
Let \(Q:\Omega\to\Omega'\) be measurable between compact metrizable spaces, let \(\mu\) be a Borel probability measure on \(\Omega\), and let \(\nu=Q_*\mu\).  The pullback
\begin{equation}
 J:L^2(\Omega',\nu)\longrightarrow L^2(\Omega,\mu),
 \qquad
 Jf=f\circ Q,
 \label{eq:ch6-L2-pullback}
\end{equation}
is an isometry.  There exists a regular conditional probability \(\{\mu_v\}_{v\in\Omega'}\), unique for \(\nu\)-almost every \(v\), such that
\begin{equation}
 (J^*h)(v)=\int_\Omega h(u)\,\mu_v(du)
 \label{eq:ch6-adjoint-conditional-expectation}
\end{equation}
for \(h\in L^2(\Omega,\mu)\).  The operator \(JJ^*\) is the orthogonal projection onto the closed subspace of \(Q\)-measurable functions.
\end{theorem}

\begin{proof}
The pushforward identity gives
\begin{equation}
 \|Jf\|_{L^2(\mu)}^2
 =\int|f(Q(u))|^2\,\mu(du)
 =\int|f(v)|^2\,\nu(dv),
 \label{eq:ch6-pullback-isometry-proof}
\end{equation}
so \(J\) is an isometry.  Compact metrizable spaces are standard Borel.  The disintegration theorem therefore supplies regular conditional probabilities satisfying
\begin{equation}
 \int h(u)\,\mu(du)
 =\int_{\Omega'}\int_\Omega h(u)\,\mu_v(du)\,\nu(dv),
 \qquad
 \mu_v(Q^{-1}(v))=1
 \label{eq:ch6-regular-disintegration}
\end{equation}
for \(\nu\)-almost every \(v\); see \cite{Bogachev2007}.  For \(f\in L^2(\nu)\) and \(h\in L^2(\mu)\),
\begin{align}
 \langle Jf,h\rangle_{L^2(\mu)}
 &=\int\overline{f(Q(u))}h(u)\,\mu(du) \\
 &=\int_{\Omega'}\overline{f(v)}
   \left(\int h(u)\,\mu_v(du)\right)\nu(dv),
 \label{eq:ch6-adjoint-proof}
\end{align}
which proves \eqref{eq:ch6-adjoint-conditional-expectation}.  Since \(J^*J=I\), \(JJ^*\) is the orthogonal projection onto \(\operatorname{Ran}J\), and that range is exactly the space of \(Q\)-measurable square-integrable functions.
\end{proof}

\begin{corollary}[Physical gauge-invariant sectors]
\label{cor:ch6-physical-pullback}
Let \(Q\) be a measurable gauge-equivariant block map with the
measurable actions and vertex embedding above. Assume that the fine
probability \(\mu\) is gauge invariant and take \(\nu=Q_*\mu\).
Then pullback maps the coarse gauge-invariant subspace isometrically into the fine gauge-invariant subspace, and \(J^*\) maps fine gauge-invariant functions to coarse gauge-invariant functions.
\end{corollary}

\begin{proof}
Every coarse transformation extends along the vertex embedding.
Equivariance and invariance of \(\mu\) therefore give invariance of
\(\nu\). The composition operators below act on equivalence classes.
If \(f\) is coarse gauge invariant, then
\begin{equation}
 Jf(g\cdot U)=f(Q(g\cdot U))=f((r_\iota g)\cdot QU)=f(QU).
 \label{eq:ch6-invariant-pullback}
\end{equation}
For the adjoint statement, let \(h\in L^2(\mu)\) be fine gauge invariant and let \(k\) be a coarse gauge transformation.  Extend \(k\) to a fine gauge transformation \(g\).  If \((U'_k f)(V)=f(k^{-1}\cdot V)\) and \((U_gH)(U)=H(g^{-1}\cdot U)\), then gauge covariance gives \(JU'_k=U_gJ\).  Gauge invariance of \(\mu\) makes \(U_g\) unitary, and \(U_gh=h\).  Hence, for every coarse \(f\),
\begin{equation}
 \langle f,U_k'^*J^*h\rangle
 =\langle JU'_kf,h\rangle
 =\langle U_gJf,h\rangle
 =\langle Jf,U_g^*h\rangle
 =\langle f,J^*h\rangle.
 \label{eq:ch6-adjoint-invariance}
\end{equation}
Thus \(J^*h\) is coarse gauge invariant.
\end{proof}

For a reflection-positive measure \(\mu\), let \(\mathscr A_+(\mu)\) be the bounded gauge-invariant positive-time functions and define
\begin{equation}
 (F,G)_{\mathrm{OS},\mu}
 =\int(\Theta F)G\,d\mu.
 \label{eq:ch6-OS-inner-product}
\end{equation}
Quotienting by the null space and completing gives \(\mathcal H_{\mathrm{OS}}(\mu)\).  The class of the constant function is denoted by \(\Omega_\mu\). For the gauge-invariant Wilson state with site reflection, the restriction excludes a genuine kernel of the unrestricted transfer operator: if \(e\) is a spatial time-zero link with distinct endpoints and \(\chi\) is a nontrivial irreducible character, then \(\|[\chi(U_e)]\|_{\mathrm{OS}}^2=\int|\chi(U_e)|^2\,d\mu>0\), since the single-link marginal is Haar by endpoint gauge invariance. Its endpoint gauge average is zero, and \(T=TP_0=P_0T\), with \(P_0\) the time-zero gauge projection, annihilates this class. With link reflection the class of a positive-time function agrees with the class of its boundary gauge average.

\begin{theorem}[Isometric embedding of Osterwalder-Schrader spaces]
\label{thm:ch6-OS-isometry}
Under the hypotheses of \cref{thm:block-rp}, pullback induces an isometry
\begin{equation}
 \mathcal J:\mathcal H_{\mathrm{OS}}(\mu')
 \longrightarrow\mathcal H_{\mathrm{OS}}(\mu),
 \qquad
 \mathcal J[F]=[F\circ Q],
 \label{eq:ch6-OS-isometry}
\end{equation}
with
\begin{equation}
 \mathcal J\Omega_{\mu'}=\Omega_\mu.
 \label{eq:ch6-vacuum-compatibility}
\end{equation}
\end{theorem}

\begin{proof}
Equation \eqref{eq:ch6-exact-OS-identity} gives
\begin{equation}
 (F,G)_{\mathrm{OS},\mu'}
 =(F\circ Q,G\circ Q)_{\mathrm{OS},\mu}.
 \label{eq:ch6-OS-isometry-proof}
\end{equation}
A coarse null vector therefore pulls back to a fine null vector.  The map is well defined and isometric on quotient classes and extends uniquely to the completions.  The constant function pulls back to the constant function.
\end{proof}

Assume that the fine and coarse reflected systems carry positive-time translations \(\tau\) and \(\tau'\).  Translation acts on observables by pullback, \((\tau F)(U)=F(\tau U)\).  Let one coarse time step equal \(b\) fine time steps, with physical spacings \(a\) and \(a'=ba\), and suppose
\begin{equation}
 Q\circ\tau^b=\tau'\circ Q.
 \label{eq:ch6-translation-covariance}
\end{equation}
Reflection positivity and translation invariance induce self-adjoint transfer contractions \(T\) and \(T'\) on the two OS spaces. Positivity in operator order is supplied on the physical Wilson space by the construction of Appendix~\ref{ch:finite}, in particular Theorem~\ref{thm:transfer-operator-properties} \cite{r11,r12}. For the exact coarse operator it then follows from \(T'=\mathcal J^*T^b\mathcal J\) in \eqref{eq:ch6-transfer-intertwining}. Positivity remains an explicit hypothesis in the abstract form comparisons below.

\begin{theorem}[Exact transfer intertwinement]
\label{thm:ch6-transfer-intertwining}
Under \eqref{eq:ch6-translation-covariance},
\begin{equation}
 \mathcal JT'=T^b\mathcal J,
 \qquad
 T'=\mathcal J^*T^b\mathcal J.
 \label{eq:ch6-transfer-intertwining}
\end{equation}
\end{theorem}

\begin{proof}
On positive-time cylinder classes,
\begin{align}
 \mathcal JT'[F]
 &=[(\tau'F)\circ Q]
 =[F\circ\tau'\circ Q] \\
 &=[F\circ Q\circ\tau^b]
 =T^b[F\circ Q]
 =T^b\mathcal J[F].
 \label{eq:ch6-transfer-intertwining-proof}
\end{align}
The cylinder classes are dense and both sides are bounded, so the equality extends to the completed spaces.  Multiplication by \(\mathcal J^*\) and \(\mathcal J^*\mathcal J=I\) give the compression identity.
\end{proof}

\begin{proposition}[Coercivity under isometric compression]
\label{prop:isometric-compression}
Let \(\mathcal J:\mathcal H'\to\mathcal H\) be an isometry with \(\mathcal J\Omega'=\Omega\).  Let \(\mathfrak a\) be a nonnegative closed quadratic form on \(\mathcal H\) satisfying
\begin{equation}
 \mathfrak a(u,u)\ge m\|P^\perp u\|^2,
 \qquad u\in\operatorname{Dom}\mathfrak a,
 \label{eq:ch6-fine-coercivity}
\end{equation}
where \(P\) projects onto \(\mathbb C\Omega\).  Suppose \(\mathcal J\operatorname{Dom}\mathfrak a'\subset\operatorname{Dom}\mathfrak a\) and
\begin{equation}
 \mathfrak a'(v,w)=\mathfrak a(\mathcal Jv,\mathcal Jw).
 \label{eq:ch6-compressed-form}
\end{equation}
Then
\begin{equation}
 \mathfrak a'(v,v)\ge m\|P'^\perp v\|^2.
 \label{eq:compressed-gap}
\end{equation}
\end{proposition}

\begin{proof}
Vacuum compatibility and isometry imply
\begin{equation}
 \mathcal JP'=P\mathcal J,
 \qquad
 \mathcal JP'^\perp=P^\perp\mathcal J.
 \label{eq:ch6-projection-intertwining}
\end{equation}
Therefore
\begin{equation}
 \mathfrak a'(v,v)
 =\mathfrak a(\mathcal Jv,\mathcal Jv)
 \ge m\|P^\perp\mathcal Jv\|^2
 =m\|P'^\perp v\|^2.
 \label{eq:ch6-compression-proof}
\end{equation}
\end{proof}

\begingroup{}
\begin{lemma}[Injectivity passes to the coarse transfer]
\label{lem:ch6-coarse-transfer-injective}
Let \(T\) be a positive self-adjoint injective contraction and let
\(T'=\mathcal J^*T^b\mathcal J\), where \(\mathcal J\) is an isometry.  Then \(T'\) is injective.
\end{lemma}

\begin{proof}
If \(T'v=0\), positivity and the compression identity give
\begin{equation}
 0=\langle v,T'v\rangle
 =\langle\mathcal Jv,T^b\mathcal Jv\rangle
 =\|T^{b/2}\mathcal Jv\|^2.
 \label{eq:ch6-coarse-injectivity-proof}
\end{equation}
Spectral calculus gives \(\ker T^{b/2}=\ker T=\{0\}\), so \(\mathcal Jv=0\).  Since \(\mathcal J\) is an isometry, \(v=0\).
\end{proof}
\endgroup{}

\begin{theorem}[Exact form intertwinement and gap preservation]
\label{thm:form-intertwine}
Assume that \(T\) is injective.  By \Cref{lem:ch6-coarse-transfer-injective}, \(T'\) is injective as well.  Define
\begin{equation}
 H=-a^{-1}\log T,
 \qquad
 H'=-(ba)^{-1}\log T'
 \label{eq:ch6-transfer-Hamiltonians}
\end{equation}
by spectral calculus.  Put
\begin{equation}
 \mathcal E^{(b)}(u,u)
 =\frac1{ba}\langle u,(I-T^b)u\rangle,
 \qquad
 \mathcal E'(v,v)
 =\frac1{ba}\langle v,(I-T')v\rangle.
 \label{eq:ch6-time-normalized-forms}
\end{equation}
Then
\begin{equation}
 \mathcal E'(v,v)=\mathcal E^{(b)}(\mathcal Jv,\mathcal Jv).
 \label{eq:ch6-exact-form-intertwining}
\end{equation}
If
\begin{equation}
 \operatorname{spec}(H)\subset\{0\}\cup[m,\infty),
 \qquad
 \ker H=\mathbb C\Omega,
 \label{eq:ch6-fine-H-gap}
\end{equation}
then
\begin{equation}
 \mathcal E'(v,v)
 \ge\frac{1-e^{-bam}}{ba}\|P'^\perp v\|^2,
 \label{eq:ch6-coarse-form-gap}
\end{equation}
and
\begin{equation}
 \operatorname{spec}(H')\subset\{0\}\cup[m,\infty).
 \label{eq:ch6-coarse-H-gap}
\end{equation}
\end{theorem}

\begin{proof}
The compression identity gives
\begin{equation}
 \langle v,(I-T')v\rangle
 =\langle\mathcal Jv,(I-T^b)\mathcal Jv\rangle,
 \label{eq:ch6-form-identity-proof}
\end{equation}
which proves \eqref{eq:ch6-exact-form-intertwining}.  Under \eqref{eq:ch6-fine-H-gap}, spectral calculus gives
\begin{equation}
 T^b\le P+e^{-bam}P^\perp.
 \label{eq:ch6-transfer-spectral-bound}
\end{equation}
If \(v\perp\Omega'\), then \(\mathcal Jv\perp\Omega\), and hence
\begin{equation}
 \langle v,T'v\rangle
 =\langle\mathcal Jv,T^b\mathcal Jv\rangle
 \le e^{-bam}\|v\|^2.
 \label{eq:ch6-coarse-transfer-bound}
\end{equation}
This proves \eqref{eq:ch6-coarse-form-gap}.  Since \(T'=e^{-baH'}\), the spectral mapping theorem implies \eqref{eq:ch6-coarse-H-gap}.
\end{proof}

\begingroup{}
\begin{proposition}[Exact blocking splits the physical spectrum]
\label{prop:ch6-exact-spectral-splitting}
In the setting of \Cref{thm:ch6-transfer-intertwining,thm:form-intertwine}, put
\begin{equation}
 \mathcal M=\mathcal J\mathcal H',
 \qquad
 \Pi_{\mathrm c}=\mathcal J\mathcal J^*,
 \qquad
 \Pi_{\mathrm e}=I-\Pi_{\mathrm c}.
 \label{eq:ch6-coarse-eliminated-projections}
\end{equation}
Then \(\mathcal M\) reduces \(T^b\) and \(H=-(ba)^{-1}\log T^b\), and
\begin{equation}
 \operatorname{spec}(H)
 =
 \operatorname{spec}(H')
 \cup
 \operatorname{spec}\!\left(H\big|_{\mathcal M^\perp}\right).
 \label{eq:ch6-exact-spectrum-splitting}
\end{equation}
If
\begin{equation}
 \ker H'=\mathbb C\Omega',
 \qquad
 H\big|_{\mathcal M^\perp}\geq\gamma_H I
 \quad\text{for some }\gamma_H>0,
 \label{eq:ch6-exact-eliminated-separation}
\end{equation}
then \(\ker H=\mathbb C\Omega\) and
\begin{equation}
 m(H)
 =
 \min\{m(H'),\gamma_H^{\mathrm{exact}}\},
 \qquad
 \gamma_H^{\mathrm{exact}}
 :=
 \inf\operatorname{spec}\!\left(H\big|_{\mathcal M^\perp}\right)
 \geq\gamma_H.
 \label{eq:ch6-exact-fine-gap}
\end{equation}
Here an absent nonvacuum block is assigned lower edge \(+\infty\).
In particular, lower bounds \(m(H')\geq m'\) and
\(H|_{\mathcal M^\perp}\geq\gamma I\) imply
\(m(H)\geq\min\{m',\gamma\}\). For every exact pullback both defects in \eqref{eq:ch6-reverse-defects} vanish, without a cyclicity assumption. Under site reflection, suppose additionally that the coarse spatial time-zero variables depend only on fine spatial time-zero variables. Then \(\Pi_{\mathrm c}\) commutes with \(T\) and with multiplication by every bounded gauge-invariant coarse time-zero observable pulled back to the fine space. The cyclic subspace of \(\Omega\) for the algebra generated by these operators is contained in \(\mathcal M\). If that subspace is dense, \(\mathcal J\) is unitary and \(H'=\mathcal J^*H\mathcal J\). A measure-preserving bijection of fine configurations which preserves the physical positive-time algebra, commutes with reflection and translation, and fixes every coarse variable induces a unitary fixing \(\mathcal M\) pointwise; if that unitary acts nontrivially on the physical space, then \(\mathcal M^\perp\ne\{0\}\).
\end{proposition}

\begin{proof}
The identity \(\mathcal JT'=T^b\mathcal J\) shows that the closed subspace
\(\mathcal M\) is invariant under the self-adjoint operator \(T^b\); hence it is reducing.  Therefore \(\Pi_{\mathrm c}\) commutes with the spectral measure of \(T^b\) and with the Borel functional calculus defining \(H\).  The isometry \(\mathcal J:\mathcal H'\to\mathcal M\) is unitary onto its range and intertwines \(T'\) with \(T^b|_{\mathcal M}\), so it also intertwines \(H'\) with \(H|_{\mathcal M}\).  This gives the orthogonal direct sum and \eqref{eq:ch6-exact-spectrum-splitting}.  Under \eqref{eq:ch6-exact-eliminated-separation}, the only zero-energy vector in \(\mathcal M\) is \(\Omega=\mathcal J\Omega'\), while the eliminated block has no zero mode.  Taking the lower spectral edge on \(\Omega^\perp\) gives \eqref{eq:ch6-exact-fine-gap}. The compression identity gives \(\epsilon=0\), and reduction gives \(\Pi_{\mathrm c}T^b\Pi_{\mathrm e}=0\), hence \(\delta=0\). Since \(0\le T\le I\), continuous functional calculus gives \(T=(T^b)^{1/b}\), so \(\Pi_{\mathrm c}\) commutes with \(T\). For a bounded gauge-invariant coarse time-zero function \(g\), put \(h=g\circ Q\) and \(k=(\|h\|_\infty^2-|h|^2)^{1/2}\). Site reflection fixes these time-zero variables, and reflection positivity gives
\begin{equation}
 \|h\|_\infty^2\|[F]\|_{\mathrm{OS}}^2-\|[hF]\|_{\mathrm{OS}}^2
 =\|[kF]\|_{\mathrm{OS}}^2\ge0.
\end{equation}
Thus multiplication by \(h\) preserves null vectors and extends to a bounded operator \(M_h\) with \(\|M_h\|\le\|h\|_\infty\); the OS pairing gives \(M_h^*=M_{\bar h}\). On coarse cylinder classes, \(M_h\mathcal J[F']=\mathcal J[gF']\), and the same identity holds for \(\bar g\). By density \(\mathcal M\) is invariant under the multiplier and its adjoint, hence reducing. It contains \(\Omega=\mathcal J\Omega'\), so it contains the stated cyclic subspace. Density of that subspace makes \(\mathcal J\) onto, and the physical coarse spacing gives \(H'=-(ba)^{-1}\log T'=\mathcal J^*H\mathcal J\). For the stated symmetry \(s\), preservation of the OS pairing makes \(U_s[F]=[F\circ s^{-1}]\) unitary, and \(Q\circ s=Q\) gives \(U_s\mathcal J=\mathcal J\); a nonidentity \(U_s\) therefore forces the closed range to be proper.
\end{proof}
\endgroup{}

\Dtopic{technical.20}{Reverse comparison and the discarded sectors}
\begin{corollary}[Form comparison with a quantified defect]
\label{cor:ch6-defective-form-comparison}
Let \(\widetilde T'\) be a positive self-adjoint contraction on \(\mathcal H'\) with the same vacuum as \(T'\), and suppose
\begin{equation}
 \|\widetilde T'-\mathcal J^*T^b\mathcal J\|\le\varepsilon.
 \label{eq:ch6-transfer-defect}
\end{equation}
Then
\begin{equation}
 \widetilde{\mathcal E}'(v,v)
 \ge\mathcal E^{(b)}(\mathcal Jv,\mathcal Jv)
 -\frac{\varepsilon}{ba}\|v\|^2,
 \label{eq:ch6-defective-form-bound}
\end{equation}
where \(\widetilde{\mathcal E}'=(ba)^{-1}\langle\cdot,(I-\widetilde T')\cdot\rangle\).  Under \eqref{eq:ch6-fine-H-gap},
\begin{equation}
 \widetilde{\mathcal E}'(v,v)
 \ge\frac{1-e^{-bam}-\varepsilon}{ba}\|P'^\perp v\|^2
 \label{eq:ch6-defective-gap}
\end{equation}
for \(v\perp\Omega'\).
\end{corollary}

\begin{proof}
The norm estimate gives
\begin{equation}
 \left|\langle v,(\widetilde T'-\mathcal J^*T^b\mathcal J)v\rangle\right|
 \le\varepsilon\|v\|^2.
 \label{eq:ch6-defect-quadratic}
\end{equation}
Substitution into the form definition proves \eqref{eq:ch6-defective-form-bound}; combining it with \eqref{eq:ch6-coarse-form-gap} proves \eqref{eq:ch6-defective-gap}.
\end{proof}

\begingroup{}
\begin{definition}[Blocking defects and eliminated sector]
\label{def:ch6-reverse-defects}
Let \(T\) and \(T'\) be positive self-adjoint injective contractions on
\(\mathcal H\) and \(\mathcal H'\), respectively.  Let
\(\mathcal J:\mathcal H'\to\mathcal H\) be an isometry satisfying
\(\mathcal J\Omega'=\Omega\), \(T'\Omega'=\Omega'\), and \(T^b\Omega=\Omega\).
Put \(\tau=ba\) and
\begin{equation}
 \Pi_{\mathrm c}=\mathcal J\mathcal J^*,
 \qquad
 \Pi_{\mathrm e}=I-\Pi_{\mathrm c},
 \qquad
 \epsilon=\|\mathcal J^*T^b\mathcal J-T'\|,
 \qquad
 \delta=\|\Pi_{\mathrm c}T^b\Pi_{\mathrm e}\|.
 \label{eq:ch6-reverse-defects}
\end{equation}
The time-normalized fine blocked form and coarse form are
\begin{equation}
 \mathcal E_\tau(u_1,u_2)
 =\frac1{\tau}\langle u_1,(I-T^b)u_2\rangle,
 \qquad
 \mathcal E'(v_1,v_2)
 =\frac1{\tau}\langle v_1,(I-T')v_2\rangle.
 \label{eq:ch6-reverse-forms}
\end{equation}

\end{definition}
\endgroup{}

\begingroup{}
\begin{lemma}[Coarse-eliminated block decomposition]
\label{lem:ch6-reverse-block}
For \(u\in\mathcal H\), set \(v=\mathcal J^*u\) and
\(w=\Pi_{\mathrm e}u\).  Then \(u=\mathcal Jv+w\),
\(\|u\|^2=\|v\|^2+\|w\|^2\), and
\(u\perp\Omega\) if and only if \(v\perp\Omega'\).  Moreover,
\begin{equation}
 \mathcal E_\tau(u,u)
 =
 \mathcal E_\tau(\mathcal Jv,\mathcal Jv)
 +2\operatorname{Re}\mathcal E_\tau(\mathcal Jv,w)
 +\mathcal E_\tau(w,w),
 \label{eq:ch6-reverse-block-expansion}
\end{equation}
with
\begin{align}
 \left|
 \mathcal E_\tau(\mathcal Jv,\mathcal Jv)-\mathcal E'(v,v)
 \right|
 &\leq\frac{\epsilon}{\tau}\|v\|^2,
 \label{eq:ch6-reverse-diagonal-defect}\\
 \mathcal E_\tau(\mathcal Jv,w)
 &=-\frac1{\tau}\langle\mathcal Jv,T^bw\rangle,
 &
 \left|\mathcal E_\tau(\mathcal Jv,w)\right|
 &\leq\frac{\delta}{\tau}\|v\|\,\|w\|.
 \label{eq:ch6-reverse-cross-defect}
\end{align}
\end{lemma}

\begin{proof}
Since \(\Pi_{\mathrm c}u=\mathcal J\mathcal J^*u=\mathcal Jv\), orthogonality of
\(\Pi_{\mathrm c}\) and \(\Pi_{\mathrm e}\) gives the decomposition and norm identity.  Vacuum compatibility gives
\(\langle\Omega,u\rangle=\langle\Omega',v\rangle\).  The diagonal identity is
\begin{equation}
 \mathcal E_\tau(\mathcal Jv,\mathcal Jv)-\mathcal E'(v,v)
 =
 -\frac1{\tau}
 \langle v,(\mathcal J^*T^b\mathcal J-T')v\rangle,
\end{equation}
which implies \eqref{eq:ch6-reverse-diagonal-defect}.  Finally,
\(\langle\mathcal Jv,w\rangle=0\) and
\(\langle\mathcal Jv,T^bw\rangle
=\langle\mathcal Jv,\Pi_{\mathrm c}T^b\Pi_{\mathrm e}w\rangle\), proving
\eqref{eq:ch6-reverse-cross-defect} and the expansion.
\end{proof}
\endgroup{}

\begingroup{}
\begin{theorem}[Defective reverse-transfer criterion]
\label{thm:ch6-reverse-transfer}
Assume \Cref{def:ch6-reverse-defects}.  Let
\begin{equation}
 H'=-\tau^{-1}\log T',
 \qquad
 H=-a^{-1}\log T=-\tau^{-1}\log T^b,
\end{equation}
and suppose
\begin{equation}
 \ker H'=\mathbb C\Omega',
 \qquad
 \operatorname{spec}(H')\subset\{0\}\cup[m',\infty)
 \quad(m'>0).
 \label{eq:ch6-reverse-coarse-gap}
\end{equation}
Assume also the eliminated-sector estimate
\begin{equation}
 \mathcal E_\tau(w,w)\geq\gamma\|w\|^2
 \qquad
 (w\in\Pi_{\mathrm e}\mathcal H)
 \label{eq:ch6-reverse-eliminated-gap}
\end{equation}
for some \(\gamma>0\).  When \(\Pi_{\mathrm e}\mathcal H\neq\{0\}\), this is equivalent to
\begin{equation}
 \|\Pi_{\mathrm e}T^b\Pi_{\mathrm e}\|
 \leq1-\tau\gamma
 \quad\text{on }\Pi_{\mathrm e}\mathcal H.
 \label{eq:ch6-reverse-eliminated-norm}
\end{equation}
If \(\Pi_{\mathrm e}\mathcal H=\{0\}\), the form condition is vacuous,
\(\delta=c=0\), and no operator-norm equivalence is asserted.  Define
\begin{equation}
 \mathfrak m'_\tau=\frac{1-e^{-\tau m'}}{\tau},
 \qquad
 A=\mathfrak m'_\tau-\frac{\epsilon}{\tau},
 \qquad
 c=\frac{\delta}{\tau},
 \label{eq:ch6-reverse-diagonal-constants}
\end{equation}
and assume
\begin{equation}
 A>0,
 \qquad
 c^2<A\gamma.
 \label{eq:ch6-reverse-positivity-condition}
\end{equation}
Then
\begin{equation}
 \mathcal E_\tau(u,u)\geq\lambda_{\mathrm{rev}}\|u\|^2
 \qquad
 (u\perp\Omega),
 \label{eq:ch6-reverse-fine-form-gap}
\end{equation}
where
\begin{equation}
 \lambda_{\mathrm{rev}}
 =
 \frac{
 A+\gamma-\sqrt{(A-\gamma)^2+4c^2}
 }{2}>0.
 \label{eq:ch6-reverse-constant}
\end{equation}
Consequently \(\ker H=\mathbb C\Omega\), and, when
\(\Omega^\perp\neq\{0\}\),
\begin{equation}
 0<\tau\lambda_{\mathrm{rev}}<1,
 \qquad
 \operatorname{spec}(H)
 \subset
 \{0\}\cup[\mu_{\mathrm{rev}},\infty),
 \qquad
 \mu_{\mathrm{rev}}
 =
 -\frac1{\tau}\log(1-\tau\lambda_{\mathrm{rev}})
 \geq\lambda_{\mathrm{rev}}.
 \label{eq:ch6-reverse-fine-energy-gap}
\end{equation}
If \(\epsilon=\delta=0\), \(m'\) is the exact coarse Hamiltonian gap,
and \(\gamma\) is the exact eliminated-sector time-normalized lower edge, then
\begin{equation}
 A=\mathfrak m'_\tau
 =\frac{1-e^{-\tau m'}}{\tau},
\end{equation}
and spectral mapping recovers the exact direct-sum splitting in
\eqref{eq:ch6-exact-spectrum-splitting}.  For nonoptimal lower bounds, the
conclusion remains the stated lower bound.
\end{theorem}

\begin{proof}
Let \(u\perp\Omega\) and use \Cref{lem:ch6-reverse-block}.  Then
\(v\perp\Omega'\), and \eqref{eq:ch6-reverse-coarse-gap} gives
\(\mathcal E'(v,v)\geq\mathfrak m'_\tau\|v\|^2\).  Equations
\eqref{eq:ch6-reverse-block-expansion}-\eqref{eq:ch6-reverse-cross-defect}
and \eqref{eq:ch6-reverse-eliminated-gap} therefore imply
\begin{equation}
 \mathcal E_\tau(u,u)
 \geq
 A\|v\|^2-2c\|v\|\|w\|+\gamma\|w\|^2.
 \label{eq:ch6-reverse-two-block-bound}
\end{equation}
If \(\Pi_{\mathrm e}\mathcal H=\{0\}\), then \(w=0\) and \(c=0\), so
\eqref{eq:ch6-reverse-two-block-bound} reduces to
\(\mathcal E_\tau(u,u)\geq A\|u\|^2\).  In that case the displayed value
\(\lambda_{\mathrm{rev}}=\min\{A,\gamma\}\) is a valid, possibly nonoptimal,
lower bound.
The smaller eigenvalue of
\(\left(\begin{smallmatrix}A&-c\\-c&\gamma\end{smallmatrix}\right)\)
is \(\lambda_{\mathrm{rev}}\), and \eqref{eq:ch6-reverse-positivity-condition}
is precisely the condition that it be positive.  This proves
\eqref{eq:ch6-reverse-fine-form-gap} and excludes every additional vector in
\(\ker(I-T^b)\), so \(\ker H=\mathbb C\Omega\).  On \(\Omega^\perp\), the spectral
variable \(E\) of \(H\) is mapped in \(\mathcal E_\tau\) to
\((1-e^{-\tau E})/\tau\).  Inverting this increasing function gives
\eqref{eq:ch6-reverse-fine-energy-gap}.  If the vacuum complement is nonzero,
injectivity of \(T\) rules out equality \(\tau\lambda_{\mathrm{rev}}=1\).
\end{proof}
\endgroup{}

\begingroup{}
\begin{corollary}[Iteration of defective reverse transfer]
\label{cor:ch6-reverse-iteration}
Consider a blocking chain \(k=0,\ldots,K-1\) with
\(a_{k+1}=b_ka_k\).  Assume that every step satisfies the hypotheses of
\Cref{thm:ch6-reverse-transfer}, including the rank-one coarse zero space and
the strictly positive eliminated-sector bound.  At step \(k\), let
\(\epsilon_k,\delta_k,\gamma_k\) be the corresponding quantities, and let \(\mathsf g_{k+1}>0\) be
a certified lower bound for the coarse one-step form
\(a_{k+1}^{-1}(I-T_{k+1})\) on its vacuum complement.  Put
\begin{equation}
 \begin{aligned}
  \beta_k^{\mathrm{rev}}&=\frac{\epsilon_k}{a_{k+1}},
  &\qquad
  A_k&=\mathsf g_{k+1}-\beta_k^{\mathrm{rev}},
  &\qquad
  c_k&=\frac{\delta_k}{a_{k+1}},
  \\
  \lambda_k&=
  \frac{A_k+\gamma_k-
  \sqrt{(A_k-\gamma_k)^2+4c_k^2}}{2}.
 \end{aligned}
 \label{eq:ch6-reverse-chain-constants}
\end{equation}
Starting with the terminal certificate, suppose at each backward step that
\(A_k>0\) and \(c_k^2<A_k\gamma_k\).  If \(a_{k+1}\lambda_k<1\),
the corresponding energy and fine one-step form bounds are
\begin{equation}
 \mu_k=-\frac1{a_{k+1}}\log(1-a_{k+1}\lambda_k),
 \qquad
 \mathsf g_k=
 \frac{1-(1-a_{k+1}\lambda_k)^{1/b_k}}{a_k}.
 \label{eq:ch6-reverse-nonlinear-map}
\end{equation}
If \(a_{k+1}\lambda_k\geq1\), then \(\Omega_k^\perp=\{0\}\).
In this case set \(\mu_k=\mathsf g_k=\lambda_k\) as lower bounds on the
zero subspace.  This convention makes no assertion of a positive-energy
state.  If \(a_K\mathsf g_K<1\), only the first case occurs.
If, in addition, \(\gamma_k\geq \mathsf g_{k+1}\) and
\begin{equation}
 \eta_k=\frac{c_k}{\sqrt{A_k\gamma_k}}<1,
 \qquad
 r_k=1-\eta_k,
 \label{eq:ch6-reverse-coupling-loss}
\end{equation}
then
\begin{equation}
 \mathsf g_k\geq r_k(\mathsf g_{k+1}-\beta_k^{\mathrm{rev}}),
 \label{eq:ch6-reverse-one-step-recurrence}
\end{equation}
and hence the exact weighted iteration of this lower recurrence is
\begin{equation}
 \mathsf g_0
 \geq
 \left(\prod_{k=0}^{K-1}r_k\right)\mathsf g_K
 -
 \sum_{j=0}^{K-1}
 \left(\beta_j^{\mathrm{rev}}\prod_{k=0}^{j}r_k\right).
 \label{eq:ch6-reverse-weighted-recurrence}
\end{equation}
Thus a terminal bound \(\mathsf g_K\geq \mathsf g_{\mathrm{IR}}>0\) gives
\(\mathsf g_0\geq\rho\) uniformly in \(K\) whenever there is
\(\rho>0\) such that
\begin{equation}
 \left(\prod_{k=0}^{K-1}r_k\right)\mathsf g_{\mathrm{IR}}
 -
 \sum_{j=0}^{K-1}
 \left(\beta_j^{\mathrm{rev}}\prod_{k=0}^{j}r_k\right)
 \geq\rho
 \qquad\text{for every }K.
 \label{eq:ch6-reverse-residual-margin}
\end{equation}
For truncations of a common sequence of losses, a sufficient infinite-chain condition is
\(\sum_k\eta_k<\infty\), \(R_\infty:=\prod_k r_k>0\), and
\begin{equation}
 \sum_{j\geq0}\beta_j^{\mathrm{rev}}\prod_{k=0}^{j}r_k
 \leq R_\infty \mathsf g_{\mathrm{IR}}-\rho.
\end{equation}
\begingroup{}%
Because \(0\leq\eta_k<1\) and \(r_k=1-\eta_k\), the conditions
\(\sum_k\eta_k<\infty\) and
\(R_\infty=\prod_k(1-\eta_k)>0\) are equivalent by the standard
infinite-product criterion.  Both are displayed only to exhibit separately
the summability of the coupling losses and the surviving multiplicative
factor in the residual bound.\endgroup{}
\end{corollary}

\begin{proof}
The two-block estimate in \Cref{thm:ch6-reverse-transfer}, with
\(\mathsf g_{k+1}\) as coarse form bound, gives \(\lambda_k\) for the blocked
fine form.  For \(u\perp\Omega_k\) this implies
\begin{equation}
 \langle u,T_k^{b_k}u\rangle\leq(1-a_{k+1}\lambda_k)\|u\|^2.
\end{equation}
Since \(T_k^{b_k}\) is positive and injective, its quadratic form is
strictly positive on nonzero vectors.  Thus \(a_{k+1}\lambda_k\geq1\)
forces \(u=0\), and both bounds hold trivially.  Otherwise, invert
\(E\mapsto a_{k+1}^{-1}(1-e^{-a_{k+1}E})\), then apply the corresponding
map at \(a_k=a_{k+1}/b_k\).  This gives \eqref{eq:ch6-reverse-nonlinear-map}
and \(a_k\mathsf g_k<1\).  Since \(\lambda_k\leq A_k\leq\mathsf g_{k+1}\),
backward induction proves the assertion for \(a_K\mathsf g_K<1\).
In either case \(\mathsf g_k\geq\lambda_k\), by monotonicity in the time
step in the first case and equality in the second.  From \eqref{eq:ch6-reverse-two-block-bound} and
\(2\sqrt{A_k\gamma_k}\|v\|\|w\|
\leq A_k\|v\|^2+\gamma_k\|w\|^2\), one obtains
\(\lambda_k\geq(1-\eta_k)\min\{A_k,\gamma_k\}=r_kA_k\), proving
\eqref{eq:ch6-reverse-one-step-recurrence}.  Iteration gives
\eqref{eq:ch6-reverse-weighted-recurrence}; the remaining assertions are
exactly the requirement that its right-hand side retain a positive residual
margin.
\end{proof}
\begin{lemma}[Single-slice compression]
\label{lem:ch6-single-slice}
Let \(\mu\) be a stationary probability on a standard Borel path space,
reflection invariant and reflection positive for site reflection. Use the
physical Osterwalder--Schrader space of \eqref{eq:ch6-OS-inner-product},
write \(\Omega=\Omega_\mu\), and let \(T\) be the transfer contraction induced
by time translation on the positive-time representatives. Assume \(T\)
is positive and injective as in Definition~\ref{def:ch6-reverse-defects}.
Let \(Y_t\) be the translated spatial configuration with law \(\nu\). Suppose
that the compact spatial gauge group acts jointly measurably and preserves
\(\nu\). Write \(q\) for its orbit map with the quotient sigma algebra,
\(Z_t=q(Y_t)\), and \(\bar\nu=q_*\nu\). Assume \(Z_0\) is a gauge-invariant
positive-time observation fixed by site reflection.

Pullback by \(q\) identifies \(L^2(\bar\nu)\) isometrically with the full
\(L^2(\nu)^{\mathcal G}\). In this identification,
\(J_1 f=[f(Z_0)]\) extends from bounded measurable functions to an
isometry into \(\mathcal H_{\mathrm{OS}}(\mu)\) with \(J_1\mathbf1=\Omega\).
For every integer \(n\ge1\) the compression \(P_n=J_1^*T^nJ_1\) has a
reversible Markov kernel with
\begin{equation}
 (P_n g)(z)=\mathbb E[g(Z_n)\mid Z_0=z]\qquad
 \text{for }\bar\nu\text{-almost every }z .
\end{equation}
For an orbit function \(g\), the corresponding conditional expectation
given \(Y_0\) equals \((P_ng)(q(Y_0))\) exactly when that raw conditional
expectation belongs to the orbit pullback range. The compression
preserves constants and nonnegative functions and is positive and
injective as a Hilbert-space operator. With \(T'=P_b\) and
\(\mathcal J=J_1\), Definition~\ref{def:ch6-reverse-defects} applies with
\(\epsilon=0\) and \(\delta=\|J_1J_1^*T^b(I-J_1J_1^*)\|\).
In particular \(P_{2b}\ne P_b^2\) implies \(\delta>0\). No semigroup law
for the compressions is assumed. Even for a finite reversible Markov
transfer, zero compression discrepancy can coexist with a strictly
positive cross term.
\end{lemma}
\begin{proof}
The orbit pullback is isometric by pushforward and its image is invariant.
If a measurable representative is fixed almost everywhere for each gauge
transformation, Fubini shows that at almost every slice point the transformed
value equals the original for Haar-almost every transformation. Thus the
normalized Haar average agrees with the representative almost everywhere.
Set the average to zero on orbits where the integral fails to exist.
Right invariance preserves this convention and makes the average constant on every orbit,
so it descends measurably by the quotient sigma algebra. This proves
surjectivity onto the invariant space.

Site reflection fixes \(Z_0\), which gives the stated isometry and vacuum
by density. The two-time pairing is
\begin{equation}
 \langle J_1 f,T^nJ_1g\rangle
 =\mathbb E[\overline{f(Z_0)}g(Z_n)] .
\end{equation}
Disintegrating the path law given \(Z_0\) and pushing forward by \(Z_n\)
gives the kernel. The formula conditions on the orbit. Conditioning on
the full \(Y_0\) can retain additional information, even for an invariant
function of the later configuration. Indeed, if \(R\) denotes the orbit
pullback and \(C_n\) the unquotiented conditional expectation operator,
then composition of pullbacks gives \(P_n=R^*C_nR\). Thus
\(R P_ng=RR^* C_n Rg\), the orthogonal projection of the raw conditional
expectation, proving the stated criterion. Self-adjointness of \(T^n\) gives
reversibility. Positivity and injectivity give strict positivity of its
quadratic form on every nonzero vector in the isometric image.
Finally the compression discrepancy vanishes by definition, while
\(P_{2b}-P_b^2=J_1^*T^b(I-J_1J_1^*)T^bJ_1\) would vanish if \(\delta=0\).

For the finite transfer example take the uniform law on \(00,01,10,11\)
and the invariant functions under simultaneous bit flip. Let \(A\) average
over all four states and \(B\) average the pair \(00,01\) while fixing the
others. The symmetric stochastic operator
\(K=\frac12 A+\frac14(I+B)\) is a positive injective contraction because
\(A,B\) are orthogonal projections. On the indicator of equal bits its
values at \(00,11\) are \(5/8,3/4\). Their orbit average is \(11/16\).
Thus the invariant subspace fails to be preserved. For its inclusion
and the exact one-step compression the discrepancy is zero, but
self-adjointness forces a nonzero cross term.
\end{proof}
\endgroup{}

\begingroup{}
\begin{lemma}[Monotonicity of the certified reverse chain]
\label{lem:ch7-chain-monotonicity}
Assume that a finite reverse chain satisfies the hypotheses of Corollary~\ref{cor:ch6-reverse-iteration}.  Let \(\mu_K>0\), initialize
\begin{equation}
 \mathsf g_K=\frac{1-e^{-a_K\mu_K}}{a_K},
 \label{eq:ch7-terminal-energy-parametrization}
\end{equation}
and define \(\lambda_k,\mu_k,\mathsf g_k\) recursively by \eqref{eq:ch6-reverse-chain-constants} and \eqref{eq:ch6-reverse-nonlinear-map}.  Then
\begin{equation}
 \mu_k\le\mu_{k+1},
 \qquad 0\le k<K,
 \label{eq:ch7-mu-monotone}
\end{equation}
and
\begin{equation}
 \mathsf g_k\le\mu_k\le\mu_K,
 \qquad
 \sup_{0\le k<K}\mathsf g_{k+1}\le\mu_K.
 \label{eq:ch7-certified-chain-supremum}
\end{equation}
\end{lemma}
\begin{proof}
The smaller eigenvalue in \eqref{eq:ch6-reverse-chain-constants} satisfies \(\lambda_k\le A_k\le \mathsf g_{k+1}\).  If \(\mathsf g_{k+1}=(1-e^{-a_{k+1}\mu_{k+1}})/a_{k+1}\), applying the increasing function \(x\mapsto-a_{k+1}^{-1}\log(1-a_{k+1}x)\) gives \(\mu_k\le\mu_{k+1}\).  Backward induction from \eqref{eq:ch7-terminal-energy-parametrization} proves \eqref{eq:ch7-mu-monotone}.  The inequality \(1-e^{-x}\le x\) gives \(\mathsf g_k\le\mu_k\); combining it with monotonicity proves \eqref{eq:ch7-certified-chain-supremum}.
\end{proof}
\endgroup{}

The defect in \eqref{eq:ch6-defective-gap} is divided by the physical coarse time step \(ba\).  A fixed dimensionless error at every scale is therefore not summable in a continuum argument.  Later comparisons must produce scale decay strong enough after physical normalization. 
Let \(\mathscr C'\) be a nonempty finite set of coarse cells, for example coarse blocks, plaquettes, or links, supplied with a fixed finite-range adjacency graph.  A coarse polymer is a nonempty connected subset of \(\mathscr C'\).  If \(X\) is a fine polymer, its coarse shadow \(\sigma(X)\subset\mathscr C'\) is a specified set of coarse cells whose variables determine the corresponding conditional activity.
One may enlarge this set to control geometry, charging the enlarged set in every weighted estimate.
A constant activity may have empty shadow.

\Dtopic{technical.21}{Locality of the blocked Wilson interaction}
\begin{definition}[Conditional polymer gas]
\label{def:ch6-conditional-polymer-gas}
Let \(\mathfrak P\) be a finite family of fine polymers with a symmetric, reflexive incompatibility relation \(X\not\sim Y\).  A conditional activity is a continuous function
\begin{equation}
 z_X:\mathscr A_{\mathbb L'}\longrightarrow\mathbb C
 \label{eq:ch6-conditional-activity}
\end{equation}
depending only on the coarse variables in \(\sigma(X)\).  The conditional polymer partition function is
\begin{equation}
 \mathcal Z(V)
 =\sum_{\Gamma\subset\mathfrak P\,\mathrm{compatible}}
   \prod_{X\in\Gamma}z_X(V),
 \label{eq:ch6-conditional-partition-function}
\end{equation}
where the empty product equals one.
\end{definition}

For an ordered tuple \(\boldsymbol X=(X_1,\ldots,X_n)\), define the Ursell coefficient
\begin{equation}
 \phi^T(X_1,\ldots,X_n)
 =\sum_{\substack{\mathfrak g\text{ connected graph}\\
                   \text{on }\{1,\ldots,n\}}}
  \prod_{\{i,j\}\in E(\mathfrak g)}
  \bigl(-\mathbf1_{\{X_i\not\sim X_j\}}\bigr),
 \label{eq:ch6-Ursell-coefficient}
\end{equation}
with \(\phi^T(X)=1\), and define the cluster shadow
\begin{equation}
 \Sigma(\boldsymbol X)=\bigcup_{j=1}^n\sigma(X_j).
 \label{eq:ch6-cluster-shadow}
\end{equation}

\begin{definition}[Uniform conditional cluster bound]
\label{def:ch6-uniform-cluster-bound}
For \(\alpha\ge0\), the conditional activities satisfy the uniform cluster bound with constant \(M_\alpha\) if
\begin{equation}
 M_\alpha
 =\sup_{c\in\mathscr C'}
  \sum_{n\ge1}\frac1{n!}
  \sum_{\substack{(X_1,\ldots,X_n)\in\mathfrak P^n\\
                   c\in\Sigma(\boldsymbol X)}}
  |\phi^T(\boldsymbol X)|
  e^{\alpha|\Sigma(\boldsymbol X)|}
  \prod_{j=1}^n\|z_{X_j}\|_\infty
 <\infty.
 \label{eq:ch6-uniform-cluster-bound}
\end{equation}
\end{definition}

\begin{theorem}[Conditional Koteck\'y-Preiss criterion]
\label{thm:ch6-conditional-KP}
Use the finite gas of \cref{def:ch6-conditional-polymer-gas}, with
\(X\not\sim X\) for each label. Fix \(\alpha\ge0\) and put
\begin{equation}
 A_X=\|z_X\|_\infty e^{\alpha|\sigma(X)|}.
 \label{eq:ch6-weighted-conditional-activity}
\end{equation}
Suppose that there exists \(a:\mathfrak P\to[0,\infty)\) such that
\begin{equation}
 \sum_{Y:Y\not\sim X}A_Ye^{a(Y)}\le a(X)
 \qquad(X\in\mathfrak P).
 \label{eq:ch6-conditional-KP-condition}
\end{equation}
Write \(\mathcal Z_t\) for the partition function with activities \(t z_X\).
The connected Mayer series converges absolutely with a common summable majorant
for all \(V\) and \(|t|\le1\). It gives a logarithm of \(\mathcal Z_t(V)\)
analytic on the closed disk and zero at \(t=0\).
Write \(\log\mathcal Z\) for its value at \(t=1\).
The partition function is nonzero throughout the disk, and \eqref{eq:ch6-uniform-cluster-bound} holds with
\begin{equation}
 M_\alpha
 \le\sup_{c\in\mathscr C'}
  \sum_{X:c\in\sigma(X)}A_Xe^{a(X)}.
 \label{eq:ch6-KP-M-bound}
\end{equation}
\end{theorem}

\begin{proof}
The hard-core tree-graph inequality bounds the absolute Ursell coefficient by the sum over labelled spanning trees whose edges join incompatible polymers \cite{r55,Brydges1986}.  Write \(w_X=A_X\).  Let \(R_k(X)\) be the rooted-tree sum of depth at most \(k\), with the activity of the root omitted.  Decomposition into the unordered family of child subtrees gives
\begin{equation}
 R_0(X)=1,
 \qquad
 R_{k+1}(X)=\exp\!\left(
  \sum_{Y:Y\not\sim X}w_YR_k(Y)
 \right).
 \label{eq:ch6-rooted-tree-recursion}
\end{equation}
Induction using \eqref{eq:ch6-conditional-KP-condition} gives \(R_k(X)\le e^{a(X)}\).  Monotone convergence and the tree-graph inequality therefore imply
\begin{equation}
 \sum_{n\ge1}\frac1{(n-1)!}
 \sum_{X_2,\ldots,X_n\in\mathfrak P}
 |\phi^T(X_1,\ldots,X_n)|
 \prod_{j=2}^nA_{X_j}
 \le e^{a(X_1)}.
 \label{eq:ch6-rooted-KP-bound}
\end{equation}
The same argument applied after multiplication of all activities by a common complex parameter \(t\), \(|t|\le1\), gives normal convergence of the connected series.  The finite-volume partition function is represented in that disk by the exponential of the connected series, normalized to one at \(t=0\), and is therefore nonzero.

For every tuple,
\begin{equation}
 e^{\alpha|\Sigma(\boldsymbol X)|}
 \le\prod_{j=1}^ne^{\alpha|\sigma(X_j)|}.
 \label{eq:ch6-shadow-submultiplicativity}
\end{equation}
If \(c\in\Sigma(\boldsymbol X)\), choose a member of the tuple whose shadow contains \(c\) as root.  Summing over all possible choices only enlarges the absolute series.  Hence \eqref{eq:ch6-rooted-KP-bound} gives
\begin{align}
 M_\alpha
 &\le\sup_{c\in\mathscr C'}
  \sum_{X_1:c\in\sigma(X_1)}A_{X_1}
  \sum_{n\ge1}\frac1{(n-1)!}
  \sum_{X_2,\ldots,X_n}
  |\phi^T(X_1,\ldots,X_n)|
  \prod_{j=2}^nA_{X_j} \\
 &\le\sup_{c\in\mathscr C'}
  \sum_{X:c\in\sigma(X)}A_Xe^{a(X)},
 \label{eq:ch6-M-alpha-proof}
\end{align}
which proves \eqref{eq:ch6-KP-M-bound}.
\end{proof}

\begin{theorem}[Connected clusters define a local coarse interaction]
\label{thm:ch6-cluster-to-potential}
Assume the hypotheses of \cref{thm:ch6-conditional-KP}.  For every subset \(Y\subseteq\mathscr C'\), including the empty set, define
\begin{equation}
 \Psi_Y(V)
 =-\sum_{n\ge1}\frac1{n!}
   \sum_{\substack{\boldsymbol X\in\mathfrak P^n\\
                    \Sigma(\boldsymbol X)=Y}}
   \phi^T(\boldsymbol X)
   \prod_{j=1}^nz_{X_j}(V).
 \label{eq:ch6-coarse-potential}
\end{equation}
Then \(\Psi_Y\) depends only on the variables in \(Y\),
\begin{equation}
 -\log\mathcal Z(V)=\sum_{Y\subseteq\mathscr C'}\Psi_Y(V),
 \label{eq:ch6-effective-potential-sum}
\end{equation}
and
\begin{equation}
 \sup_{c\in\mathscr C'}
 \sum_{Y\ni c}e^{\alpha|Y|}\|\Psi_Y\|_\infty
 \le M_\alpha.
 \label{eq:ch6-effective-potential-bound}
\end{equation}
If the activities are gauge invariant, every \(\Psi_Y\) is gauge invariant.  The empty term is constant. Suppose moreover that for every tuple whose incompatibility
graph is connected its shadow is empty or connected in the coarse graph.
Then the nonempty disconnected terms vanish, so the sum is a constant plus
an interaction on coarse polymers with the same norm bound.
Independently, if reflection acts by involutions on labels and cells,
preserves incompatibility, transports \(\sigma(\theta X)=\theta\sigma(X)\)
and satisfies \(z_X(\theta V)=z_{\theta X}(V)\), then
\begin{equation}
 \Psi_{\theta Y}(\theta V)=\Psi_Y(V).
 \label{eq:ch6-potential-reflection}
\end{equation}
\end{theorem}

\begin{proof}
Absolute uniform convergence permits regrouping by the value of \(\Sigma(\boldsymbol X)\).  Since each factor \(z_{X_j}\) depends only on \(\sigma(X_j)\), every summand in \eqref{eq:ch6-coarse-potential} depends only on their union \(Y\).  The connected-graph identity gives
\begin{equation}
 \log\mathcal Z(V)
 =\sum_{n\ge1}\frac1{n!}
  \sum_{\boldsymbol X\in\mathfrak P^n}
  \phi^T(\boldsymbol X)
  \prod_{j=1}^nz_{X_j}(V),
 \label{eq:ch6-log-cluster-expansion}
\end{equation}
which proves \eqref{eq:ch6-effective-potential-sum}.  The triangle inequality gives
\begin{align}
 \sum_{Y\ni c}e^{\alpha|Y|}\|\Psi_Y\|_\infty
 &\le\sum_{n\ge1}\frac1{n!}
  \sum_{\substack{\boldsymbol X\in\mathfrak P^n\\
                   c\in\Sigma(\boldsymbol X)}}
  |\phi^T(\boldsymbol X)|
  e^{\alpha|\Sigma(\boldsymbol X)|}
  \prod_{j=1}^n\|z_{X_j}\|_\infty \\
 &\le M_\alpha.
 \label{eq:ch6-potential-bound-proof}
\end{align}
Agreement on the empty set is automatic, proving constancy there. A tuple
with disconnected incompatibility graph has zero Ursell coefficient, since
every spanning connected graph must then use a vanishing edge factor.
The additional geometric condition thus eliminates every nonempty disconnected term.
Gauge invariance holds term by term.  Reflection is a bijection on clusters, preserves incompatibility and Ursell coefficients, and maps the shadow to \(\theta Y\), which proves \eqref{eq:ch6-potential-reflection}.
\end{proof}

In the interaction space below the indices are nonempty connected sets.
We keep the constant from the empty set separately.

\begin{definition}[Exponentially local interaction space]
\label{def:ch6-interaction-space}
Let \(\mathcal B_\alpha\) be the vector space of interactions \(\Psi=(\Psi_Y)\) with norm
\begin{equation}
 \|\Psi\|_\alpha
 =\sup_{c\in\mathscr C'}
  \sum_{Y\ni c}e^{\alpha|Y|}\|\Psi_Y\|_\infty.
 \label{eq:ch6-interaction-norm}
\end{equation}
\end{definition}

Because every \(Y\) is connected in a finite-range adjacency graph, \(|Y|\) bounds its diameter up to a fixed geometric factor.  The norm in \eqref{eq:ch6-interaction-norm} therefore controls exponential decay in diameter as well as summability per coarse cell.

\begin{proposition}[Extraction of local coordinates]
\label{prop:ch6-localizer}
Let \(\mathcal L:\mathcal B_\alpha\to\mathcal B_\alpha\) be a bounded projection commuting with coarse gauge transformations and reflection.  Every \(\Psi\in\mathcal B_\alpha\) has the unique decomposition
\begin{equation}
 \Psi=\Psi_{\mathrm{loc}}+\Psi_{\mathrm{rem}},
 \qquad
 \Psi_{\mathrm{loc}}=\mathcal L\Psi,
 \qquad
 \Psi_{\mathrm{rem}}=(I-\mathcal L)\Psi,
 \label{eq:ch6-localizer-decomposition}
\end{equation}
with
\begin{equation}
 \|\Psi_{\mathrm{loc}}\|_\alpha
 \le\|\mathcal L\|\,\|\Psi\|_\alpha,
 \qquad
 \|\Psi_{\mathrm{rem}}\|_\alpha
 \le(1+\|\mathcal L\|)\|\Psi\|_\alpha.
 \label{eq:ch6-localizer-bounds}
\end{equation}
Both terms inherit gauge invariance and reflection covariance.
\end{proposition}

\begin{proof}
Idempotence gives the direct sum \(\mathcal B_\alpha=\operatorname{Ran}\mathcal L\oplus\ker\mathcal L\), proving existence and uniqueness.  The bounds are the operator-norm inequality and the triangle inequality.  Commutation with the symmetries transfers invariance to both terms.
\end{proof}

\begin{theorem}[Local effective action after one exact step]
\label{thm:one-step-rg}
Let a fine finite-volume gauge measure have strictly positive bounded density \(W\) relative to a specified reference probability measure \(\rho\), and let \(Q\) be Borel, gauge and reflection covariant, and support preserving.  Put \(\rho_Q=Q_*\rho\).  Assume that its exact coarse density relative to \(\rho_Q\) has a specified everywhere positive version with the factorization
\begin{equation}
 \overline W(V)=W_{\mathrm{loc}}(V)\mathcal Z(V),
 \label{eq:ch6-coarse-density-factorization}
\end{equation}
where \(W_{\mathrm{loc}}>0\) is the exponential of a finite-range gauge-invariant reflection-covariant interaction and \(\mathcal Z\) satisfies \cref{thm:ch6-conditional-KP}.
Assume the connected-shadow condition and the activity symmetries of
\cref{thm:ch6-cluster-to-potential}, including termwise gauge invariance,
with continuous gauge transformations and reflection on the configuration
space, and with reflection acting by a graph automorphism on cells.
Put \(C=\operatorname{Re}\Psi_{\varnothing}\) and
\(\Phi_Y=\operatorname{Re}\Psi_Y\) for nonempty connected \(Y\).
Then
\begin{equation}
 S_{\mathrm{eff}}(V)
 =S_{\mathrm{loc}}(V)+C+\sum_Y\Phi_Y(V),
 \label{eq:ch6-one-step-effective-action}
\end{equation}
where \(S_{\mathrm{loc}}=-\log W_{\mathrm{loc}}\), \(\Phi\in\mathcal B_\alpha\), and
\begin{equation}
 \|\Phi\|_\alpha\le M_\alpha.
 \label{eq:ch6-one-step-norm-bound}
\end{equation}
All terms are gauge invariant and reflection covariant.  Any bounded symmetry-preserving complex-linear projection applied to \(\Phi\) gives the decomposition and estimates of \cref{prop:ch6-localizer}.
This conclusion concerns the interaction relative to \(\rho_Q\); it does not assert that \(\rho_Q\) is coarse Haar measure or that the reference measure itself has a local interaction.  Any such assertion needed in an iteration is an additional hypothesis.
\end{theorem}

\begin{proof}
Taking absolute values in \eqref{eq:ch6-coarse-density-factorization},
then the real logarithm, gives
\begin{equation}
 S_{\mathrm{eff}}
 =-\log W_{\mathrm{loc}}-\operatorname{Re}\log\mathcal Z.
 \label{eq:ch6-effective-action-factorized}
\end{equation}
Apply \cref{thm:ch6-cluster-to-potential} to the second term.  Real parts preserve the symmetries and contract each supremum norm, and the final assertion is \cref{prop:ch6-localizer}.
\end{proof}

The preceding theorem is abstract.  For the Wilson measure, the direct proof below obtains a symmetric interaction
at sufficiently small \(\beta\) by averaging the potentials under reflection.
This avoids requiring the chosen fiber chart to respect reflection.

\begin{definition}[Normalized Wilson plaquette deviation]
\label{def:ch6-Wilson-deviation}
Let \(\mathscr P_f\) be the fine plaquette set, and let \(R:G\to U(d_R)\) be a faithful finite-dimensional unitary representation.  Define
\begin{equation}
 w_\beta(g)
 =\exp\!\left(
   \frac{\beta}{d_R}\operatorname{Re}\operatorname{Tr}R(g)
  \right),
 \qquad g\in G,
 \label{eq:ch6-Wilson-plaquette-weight}
\end{equation}
and
\begin{equation}
 c_\beta=\int_Gw_\beta(g)\,dg,
 \qquad
 r_\beta(g)=c_\beta^{-1}w_\beta(g)-1,
 \qquad
 \vartheta(\beta)=\|r_\beta\|_{L^\infty(G)}.
 \label{eq:ch6-Wilson-deviation}
\end{equation}

\end{definition}
\begin{lemma}[Agreement of the strong-coupling parameters]
\label{lem:ch6-theta-agreement}
For the same representation and plaquette normalization as in Definition~\ref{def:ch5-theta}, the parameter $\vartheta(\beta)$ in \eqref{eq:ch6-Wilson-deviation} is the representation-summed parameter of that definition, and $\vartheta(\beta)=r_\beta(e)$.
\end{lemma}
\begin{proof}
The tensor expansion used in Proposition~\ref{prop:ch5-positive-character-expansion}, applied to \(R\), gives an absolutely uniformly convergent character expansion \(w_\beta=\sum_\lambda a_\lambda(\beta)\chi_\lambda\) with nonnegative coefficients and \(a_{\mathbf1}(\beta)=c_\beta\). Hence
\begin{equation}
 \|r_\beta\|_\infty
 =r_\beta(e)
 =\frac{e^\beta-c_\beta}{c_\beta}
 =\sum_{\lambda\ne\mathbf1}d_\lambda\frac{a_\lambda(\beta)}{c_\beta}.
\end{equation}
The upper bound follows from \(|\chi_\lambda(g)|\le d_\lambda\), and equality holds at the identity.
\end{proof}

\begin{lemma}[Uniform smallness at strong coupling]
\label{lem:ch6-Wilson-deviation-small}
The functions \(\beta\mapsto c_\beta\) and \(\beta\mapsto\vartheta(\beta)\) are continuous on \([0,\infty)\) and satisfy
\begin{equation}
 c_\beta>0,
 \qquad
 c_0=1,
 \qquad
 \vartheta(0)=0.
 \label{eq:ch6-Wilson-smallness-values}
\end{equation}
For every \(q>0\), there is \(\beta(q)>0\) such that \(\vartheta(\beta)<q\) whenever \(0\le\beta<\beta(q)\).
\end{lemma}

\begin{proof}
The function \((\beta,g)\mapsto w_\beta(g)\) is continuous and strictly positive.  On \([0,\beta_0]\times G\), it is uniformly continuous and bounded.  Haar integration gives a positive continuous function \(c_\beta\).  The map
\begin{equation}
 \beta\longmapsto c_\beta^{-1}w_\beta
 \label{eq:ch6-uniform-Wilson-map}
\end{equation}
is continuous from \([0,\beta_0]\) into \(C(G)\) in the uniform norm.  At \(\beta=0\), both \(w_0\) and \(c_0\) equal one.  Hence \(r_0=0\) and \(\vartheta(\beta)\to0\) as \(\beta\downarrow0\).
\end{proof}

Take the straight-path system of \cref{ex:ch6-straight-blocking} with factor \(b\), and use the coordinates \((V,\xi)\) from \cref{thm:ch6-Haar-disintegration}.  For a fine plaquette \(p\), let \(D(p)\) be the set of fiber coordinates on which \(r_\beta(U_p)\), written in the variables \((V,\xi)\), depends.  The plaquette dependency graph has vertex set \(\mathscr P_f\) and an edge between distinct \(p,q\) when \(D(p)\cap D(q)\ne\varnothing\).  Plaquettes with empty fiber-coordinate sets are isolated vertices.  A coordinate is read if changing that coordinate alone, with every other
coarse and fiber variable fixed, can change the factor at some configuration.
In this periodic construction use normalized Haar measure on the compact
Hausdorff second-countable group \(G\) and take \(R\) continuous with
\(d_R\ge1\). Second countability is automatic for a compact group with a
continuous faithful embedding into \(U(d_R)\).
Use positively oriented coarse
links. For each plaquette take the coarse coordinates on which its deviation
depends before fiber integration. If this set is empty, assign one marker
consisting of the coarse link in the first of its two ordered directions
at the lower corner of the block containing the plaquette base.
Here directions are ordered increasingly and the corner is found by rounding
each coordinate down to a multiple of \(b\). Denote the resulting set by \(S(p)\).
Set \(\sigma(X)=\bigcup_{p\in X}S(p)\). Join distinct coarse links if their bases,
or the bases of their reflected links, have periodic sup distance at most \(6b\)
in fine units. Use \(D_{d,b},s_{d,b},R_{d,b}\) for uniform bounds on the
maximum dependency degree, \(\max_p|S(p)|\) and
\(\max_c\#\{p:c\in S(p)\}\), respectively. The individual maxima can depend
on the box and on \(\beta\).

\begin{lemma}[Volume-independent dependency constants]
\label{lem:ch6-dependency-constants}
For fixed dimension \(d\) and block factor \(b\), the constants \(D_{d,b}\), \(s_{d,b}\), and \(R_{d,b}\) are finite and independent of the total volume.  With the path coordinates of \eqref{eq:ch6-product-coordinate-inverse}, one may use the crude estimate
\begin{equation}
 D_{d,b}\le4b\bigl(4(d-1)-1\bigr).
 \label{eq:ch6-dependency-degree-bound}
\end{equation}
\end{lemma}

\begin{proof}
A fine link belongs to at most \(2(d-1)\) plaquettes.  Along a straight path of length \(b\), the first \(b-1\) links are fiber coordinates and the last link is \((u_1\cdots u_{b-1})^{-1}V\).  A path fiber coordinate therefore occurs in at most two fine link expressions and in at most \(4(d-1)\) plaquette functions.  A plaquette contains four fine links, and each link expression involves at most \(b\) fiber coordinates.  Thus \(|D(p)|\le4b\), and each coordinate in \(D(p)\) connects \(p\) to at most \(4(d-1)-1\) additional plaquettes.  This proves \eqref{eq:ch6-dependency-degree-bound}.  Only the last edge of each path reads the corresponding coarse link.
Thus at most four coarse links are read by one plaquette, and each is
read by at most \(2(d-1)\) plaquettes. Markers add at most \(b^d d\)
plaquettes through a given coarse link, by counting the residues of
the base point and the second direction. Thus one may take
\(s_{d,b}=4\) and \(R_{d,b}=2(d-1)+b^d d\).
\end{proof}

\begin{lemma}[Connected-set count]
\label{lem:ch6-connected-set-count}
Let a finite graph have maximal degree \(D\ge1\).  The number of connected vertex sets of cardinality \(n\) containing a prescribed vertex is at most
\begin{equation}
 D^{2(n-1)}.
 \label{eq:ch6-connected-set-count}
\end{equation}
\end{lemma}

\begin{proof}
Every connected set of cardinality \(n\) contains a spanning tree rooted at the prescribed vertex.  A depth-first traversal of the tree is a walk of length \(2(n-1)\) beginning at the root and visiting every vertex of the set.  There are at most \(D^{2(n-1)}\) such walks.  Sending a walk to its visited set is surjective onto the family being counted, proving the estimate.
\end{proof}

\begin{theorem}[Exact conditional Wilson polymer representation]
\label{thm:ch6-conditional-Wilson-polymer}
For the periodic straight paths of \cref{ex:ch6-straight-blocking}
with factor \(b\) and the preceding shadow convention, the exact coarse
density of the unnormalized finite-volume Wilson measure relative to
coarse product Haar probability has the representation
\begin{equation}
 \overline W_\beta(V)
 =c_\beta^{|\mathscr P_f|}
  \sum_{\Gamma\,\mathrm{compatible}}
  \prod_{X\in\Gamma}z_X(V),
 \label{eq:ch6-exact-conditional-Wilson-gas}
\end{equation}
where polymers are nonempty connected sets in the plaquette dependency graph and two polymers are compatible when they are disjoint and no dependency edge joins them.  The activities obey
\begin{equation}
 \|z_X\|_\infty\le\vartheta(\beta)^{|X|},
 \qquad
 |\sigma(X)|\le s_{d,b}|X|.
 \label{eq:ch6-conditional-Wilson-activity-bound}
\end{equation}
The conditional integrals \(z_X\), defined by \eqref{eq:ch6-Wilson-conditional-activity}
on all plaquette subsets, are continuous, coarse-gauge invariant, determined
by \(\sigma(X)\), and satisfy \(z_{\theta X}(\theta V)=z_X(V)\).
This identity is on the full family of integrals, with no requirement
that reflection preserve connectedness in the chosen fiber coordinates.
The representation and estimates hold uniformly in the finite volume.
\end{theorem}

\begin{proof}
The fine Wilson density factors exactly as
\begin{equation}
 W_\beta(U)
 =c_\beta^{|\mathscr P_f|}
  \prod_{p\in\mathscr P_f}\bigl(1+r_\beta(U_p)\bigr).
 \label{eq:ch6-Wilson-deviation-product}
\end{equation}
Insert \(U=\Phi(V,\xi)\) and expand the finite product.  If \(A\subset\mathscr P_f\), decompose \(A\) into the connected components \(X_1,\ldots,X_k\) of the dependency graph.  Distinct components depend on disjoint sets of fiber coordinates.  Product Haar measure and Fubini's theorem therefore give
\begin{equation}
 \int_{\mathfrak F}
  \prod_{p\in A}r_\beta\bigl(U_p(\Phi(V,\xi))\bigr)\,d\xi
 =\prod_{j=1}^kz_{X_j}(V),
 \label{eq:ch6-component-factorization}
\end{equation}
where
\begin{equation}
 z_X(V)
 =\int_{\mathfrak F}
   \prod_{p\in X}
   r_\beta\bigl(U_p(\Phi(V,\xi))\bigr)\,d\xi.
 \label{eq:ch6-Wilson-conditional-activity}
\end{equation}
The integrand is independent of coordinates outside \(\bigcup_{p\in X}D(p)\), and those unused coordinates integrate to one.  Every subset \(A\) has a unique decomposition into compatible connected components, so summing \eqref{eq:ch6-component-factorization} over all \(A\) proves \eqref{eq:ch6-exact-conditional-Wilson-gas}.

Haar probability integration is contractive in the uniform norm.  Thus
\begin{equation}
 |z_X(V)|
 \le\prod_{p\in X}\|r_\beta\|_\infty
 =\vartheta(\beta)^{|X|}.
 \label{eq:ch6-Wilson-activity-contraction}
\end{equation}
The shadow bound follows by taking the union of the one-plaquette shadows.  Continuity follows from uniform continuity of the integrand on the compact product.

The fine function \(\prod_{p\in X}r_\beta(U_p)\) is gauge invariant.  Equation \eqref{eq:ch6-Wilson-conditional-activity} is its conditional expectation with respect to the equivariant map \(Q\) under product Haar measure.  By \cref{cor:ch6-physical-pullback}, conditional expectation maps fine gauge invariants to coarse gauge invariants.  Hence \(z_X\) is coarse-gauge invariant.  Reflection carries the fine integrand to that for \(\theta X\), preserves
product Haar measure and intertwines the coarse map. Both symmetries
therefore hold first almost everywhere and then everywhere by continuity
and full support of Haar measure. In particular,
\begin{equation}
 z_{\theta X}(\theta V)=z_X(V).
 \label{eq:ch6-Wilson-activity-reflection}
\end{equation}
All bounds depend only on \(d\), \(b\), and the one-plaquette function.
\end{proof}

\begin{theorem}[Explicit strong-coupling locality domain]
\label{thm:ch6-explicit-one-step-domain}
Use the preceding periodic construction with \(\alpha\ge0\).
In this theorem the three constants can be any nonnegative integer upper bounds on the
respective maxima, including the maxima themselves. Let
\begin{equation}
 \chi_{d,b,\alpha}=1+\alpha s_{d,b},
 \qquad
 q_{d,b,\alpha}(\beta)
 =D_{d,b}^{2}\vartheta(\beta)e^{\chi_{d,b,\alpha}}.
 \label{eq:ch6-one-step-q}
\end{equation}
Assume
\begin{equation}
 q_{d,b,\alpha}(\beta)<1,
 \qquad
 (D_{d,b}+1)
 \frac{\vartheta(\beta)e^{\chi_{d,b,\alpha}}}
      {1-q_{d,b,\alpha}(\beta)}
 \le1.
 \label{eq:ch6-explicit-KP-domain}
\end{equation}
Then the activities in \cref{thm:ch6-conditional-Wilson-polymer} satisfy \eqref{eq:ch6-conditional-KP-condition} with \(a(X)=|X|\).  The exact coarse effective action is
\(-|\mathscr P_f|\log c_\beta+\sum_Y\Psi_Y\),
with a real, local, gauge-invariant, reflection-covariant interaction
\(\Psi\in\mathcal B_\alpha\) indexed by nonempty connected sets. It satisfies
\begin{equation}
 \|\Psi\|_\alpha
 \le R_{d,b}
 \frac{\vartheta(\beta)e^{\chi_{d,b,\alpha}}}
      {1-q_{d,b,\alpha}(\beta)}.
 \label{eq:ch6-explicit-M-alpha}
\end{equation}
With the uniform bounds of \cref{lem:ch6-dependency-constants}
the estimate is independent of the finite volume.
\end{theorem}

\begin{proof}
By \eqref{eq:ch6-conditional-Wilson-activity-bound},
\begin{equation}
 A_Xe^{|X|}
 =\|z_X\|_\infty e^{\alpha|\sigma(X)|+|X|}
 \le\bigl(\vartheta(\beta)e^{\chi_{d,b,\alpha}}\bigr)^{|X|}.
 \label{eq:ch6-weighted-Wilson-activity}
\end{equation}
For a fixed fine plaquette \(p\), \cref{lem:ch6-connected-set-count}
(with only the singleton when \(D_{d,b}=0\)) yields
\begin{align}
 \sum_{X\ni p}A_Xe^{|X|}
 &\le\sum_{n\ge1}D_{d,b}^{2(n-1)}
 \bigl(\vartheta(\beta)e^{\chi_{d,b,\alpha}}\bigr)^n \\
 &=\frac{\vartheta(\beta)e^{\chi_{d,b,\alpha}}}
      {1-q_{d,b,\alpha}(\beta)}.
 \label{eq:ch6-anchored-Wilson-sum}
\end{align}
If \(Y\not\sim X\), then \(Y\) contains a plaquette in the closed dependency neighborhood of \(X\), whose cardinality is at most \((D_{d,b}+1)|X|\).  Dropping multiple counting and applying \eqref{eq:ch6-anchored-Wilson-sum} gives
\begin{equation}
 \sum_{Y:Y\not\sim X}A_Ye^{|Y|}
 \le(D_{d,b}+1)|X|
 \frac{\vartheta(\beta)e^{\chi_{d,b,\alpha}}}
      {1-q_{d,b,\alpha}(\beta)}
 \le|X|.
 \label{eq:ch6-Wilson-KP-proof}
\end{equation}
Thus \cref{thm:ch6-conditional-KP} applies.

For a fixed coarse cell \(c\), every polymer whose shadow contains \(c\) contains one of at most \(R_{d,b}\) fine plaquettes whose one-plaquette shadow contains \(c\).  Summing \eqref{eq:ch6-anchored-Wilson-sum} over those roots and applying \eqref{eq:ch6-KP-M-bound} proves \eqref{eq:ch6-explicit-M-alpha}.  The factor \(c_\beta^{|\mathscr P_f|}\) in \eqref{eq:ch6-exact-conditional-Wilson-gas} is independent of \(V\) and contributes only an additive constant to the effective action.  To verify connectivity, every link in \(S(p)\) has base within distance \(b\)
of the base of \(p\). A fiber coordinate read by \(p\) has base within
distance \(2b\), so dependent plaquettes have bases at distance at most \(4b\).
Consequently the shadows of equal or adjacent plaquettes form a clique
in the coarse graph. They are nonempty by construction. Following paths
of plaquettes and then paths of mutually incompatible polymers proves
connectedness of every contributing cluster shadow.
Reflection preserves the graph, whose range is at most \(8b\), since
reversal shifts a reflected link base by at most \(b\).

Apply the regrouping of \cref{thm:ch6-cluster-to-potential} before imposing
reflection symmetry. Its potentials \(F_Y\) are real since all activities are
real. The positive marginal fixes the real logarithm. Set
\(\Psi_Y(V)=(F_Y(V)+F_{\theta Y}(\theta V))/2\).
The coarse density is reflection invariant by equivariance and Haar invariance,
so this leaves the total action unchanged. Reflection permutes link coordinates,
possibly inverting them, and intertwines the gauge actions. Hence each term
remains local and gauge invariant. Reflection covariance follows by involutivity.
The weighted sum rooted at \(c\) is at most the average of the previous
bounds at \(c\) and \(\theta c\), proving the claimed estimate.
\end{proof}

\begin{corollary}[Nonempty strong-coupling interval]
\label{cor:ch6-strong-coupling-one-step}
For fixed \(G\), \(R\), \(d\), \(b\), and \(\alpha>0\), there exists \(\beta_{d,b,\alpha}>0\) such that the conclusions of \cref{thm:ch6-explicit-one-step-domain} hold for every \(0\le\beta<\beta_{d,b,\alpha}\) and every admissible periodic box,
both for the uniform bounds \(4b(4(d-1)-1),4,2(d-1)+b^d d\) and for
the corresponding individual maxima, including the markers.
\end{corollary}

\begin{proof}
The displayed uniform bounds are finite and independent of \(\beta\).
Replacing the degree and shadow size bounds by smaller maxima can only
decrease both left sides of \eqref{eq:ch6-explicit-KP-domain}
when the first inequality holds.  By \cref{lem:ch6-Wilson-deviation-small}, \(\vartheta(\beta)\to0\) as \(\beta\downarrow0\).  Both inequalities in \eqref{eq:ch6-explicit-KP-domain} therefore hold on a nonempty interval beginning at zero.
\end{proof}

\begin{remark}[Exactness, locality, and the next scale]
\label{rem:ch6-scope}
The section proves three distinct facts.  The coarse law is an exact marginal of the fine physical theory; its Osterwalder-Schrader Hilbert space embeds isometrically into the fine one; and, for the independent straight-path specialization in the stated convergent strong-coupling domain, its effective action is exponentially local.  None of these statements proves closure of an infinite renormalization trajectory.  Beyond strong coupling, one must prove that the effective interaction remains in a scale-dependent Banach space, extract all generated relevant and marginal coordinates, control large fields, and make defects such as \eqref{eq:ch6-defective-form-bound} summable after division by the physical time step.  Those are nonlinear all-scale estimates rather than consequences of exact pushforward alone.  A straight-path coarse plaquette is a fine Wilson loop, so a perimeter-law estimate suggests an obstruction to maintaining its weak-coupling chart at fixed physical scale; this is a heuristic observation, not a disproof.  A specified averaged exact map avoids reliance on single paths at the structural level, but its iterated reference measure, local decomposition, small-field estimates, and large-field bounds remain to be established.  Exactness, compactness, and gauge covariance alone do not exclude non-Gibbsian behavior.
\end{remark}

\section{Scale recursion and coarse-to-fine estimates}
\label{ch:rg}
\bookmark[level=1,dest=appendix.H]{Appendix H. Scale recursion and coarse-to-fine estimates}
\begingroup
\topic{guide.10}{Closure of the scale recursion}
\sresult{theorem.8.12}{Theorem S8.12 (relevant and stable coordinates).}
For a prescribed marginal trajectory, let $r,K,L$ be the relevant, stable and large-field coordinates. Their linear evolution operators $A_k,C_k,D_k$ have product bounds $\lambda^{-n}$ on inverse relevant propagation and $q_s^n,q_L^n$ on forward propagation over $n$ steps, with $\lambda>1$ and $0\leq q_s,q_L<1$. Let $s_k>0$ be the weights in the sequence norm $\|z\|_s=\sup_k s_k^{-1}\max(\|r_k\|,\|K_k\|,\|L_k\|)$. On the radius-$R$ ball assume the three nonlinear terms $F_k,N_k,M_k$ have sizes at zero bounded by $(f_0,n_0,m_0)s_k$ and Lipschitz increments bounded by $(\ell_F,\ell_N,\ell_M)s_k\|z-\widetilde z\|_s$. The cutoff data obey $\|K_0\|\leq\kappa_0s_0$, $\|L_0\|\leq\ell_0s_0$.

On a finite horizon with weights $s_{k,N}$ increasing in $k$, fix $\|r_{\rm phys,N}\|\leq\tau_0s_{N,N}$. The backwards relevant Green sum is bounded by
\begin{equation}
 B_\lambda(s,N)=\max_{0\leq k\leq N}\frac{\lambda^{-(N-k)}s_{N,N}
       +\sum_{j=k}^{N-1}\lambda^{-(j-k+1)}s_{j,N}}{s_{k,N}}.
\end{equation}
For either stable propagation let $M_q(s,N)$ be the maximum, including $1$ at $n=0$, of
$(q^ns_{0,N}+\sum_{j=0}^{n-1}q^{n-1-j}s_{j,N})/s_{n,N}$. Set
\begin{equation}
 \begin{aligned}
 \Upsilon_N&=\max\{B_\lambda\ell_F,M_{q_s}\ell_N,M_{q_L}\ell_M\},\\
 R_{0,N}&=\max\{B_\lambda(\tau_0+f_0),M_{q_s}(\kappa_0+n_0),M_{q_L}(\ell_0+m_0)\},
 \end{aligned}
\end{equation}
with the finite-horizon arguments understood. If $\sup_N\Upsilon_N<1$ and $\sup_NR_{0,N}/(1-\Upsilon_N)<R$, the recursions with these initial and terminal data have a unique solution in the ball, bounded by $R_{0,N}/(1-\Upsilon_N)$. To see this, solve the relevant equation backwards from $r_{\rm phys,N}$ and the stable equations forwards from $K_0,L_0$, evaluating their nonlinear terms on a candidate sequence. The product bounds give size $R_{0,N}$ at zero and Lipschitz constant $\Upsilon_N$. The contraction theorem gives the claimed solution, whose value $r_0$ is the tuned coordinate.

For the abstract infinite horizon use nonincreasing weights with finite forward convolutions $M_{q_s}(s), M_{q_L}(s)$ of \hyperref[def:ch7-admissible-sequence]{Definition~\ref*{def:ch7-admissible-sequence}}, and the boundary condition $\lambda^{-k}\|r_k\|\to0$. The backwards Green sum then has coefficient $1/(\lambda-1)$. Replace $B_\lambda$ by that coefficient in $\Upsilon$ and replace $B_\lambda(\tau_0+f_0)$ by $f_0/(\lambda-1)$ in $R_0$. Under $\Upsilon<1$ and $R_0/(1-\Upsilon)\leq R$ the same contraction proof applies. Compatibility between solutions on different finite horizons remains an additional hypothesis.

\sresult{theorem.8.17}{Theorem S8.17 (sum over large-field histories).}
The multiscale graph joins adjacent blocks at each scale and each block to its parent and children. If within-scale degree is at most $D_b$ and a parent has at most $b_*$ children, the degree is at most $D_*=D_b+b_*+1$. Assume a connected history activity satisfies $\|L(X)\|\leq\rho^{|X|}$. The number of connected histories of size $n$ containing a prescribed vertex is at most $D_*^{2(n-1)}$, by the same walk count as for S7.46. Thus if $q_L=D_*^2\rho e^\alpha<1$, for $\alpha\geq0$,
\begin{equation}
 \sum_{X\ni v} e^{\alpha |X|}\|L(X)\|\leq\frac{\rho e^\alpha}{1-q_L}.
\end{equation}
For histories meeting a finite set $S$, multiply this bound by $|S|$. All bounds are uniform in volume and horizon; the derivation of the activity penalty inside the Wilson measure is \sref{hypothesis.8.19}{S8.19}.

\sresult{theorem.8.38}{Theorem S8.38 (conditional closure on all scales).}
Assume the exact pushforward construction and the coordinate, history, gauge-identity and physical form comparisons of \sref{hypothesis.8.13}{S8.13}, \sref{hypothesis.8.19}{S8.19}, \sref{hypothesis.8.23}{S8.23} and \sref{hypothesis.8.35}{S8.35} on the same marginal and state family. The finite-horizon fixed point of S8.12 then closes the trajectory uniformly in volume and horizon. Horizon compatibility is an input in S8.13. S8.17 sums each connected large-field contribution attached to a local observable. The equivariant localizer preserves the invariant subspace and the coordinate completeness assumption accounts for every noncontracting invariant direction.

For forward form transport, the auxiliary comparison in S8.35 gives $m_{k+1}\geq(1-\alpha_k)m_k-\beta_k$. If a physical gap is known at $k_0$, iteration and $\log(1-\alpha_k)\geq-2\alpha_k$ for $0\leq\alpha_k\leq1/2$ give a common positive lower bound under \sref{equation.8.124}{(S8.124)} with a uniform positive residual. The semigroup estimate follows by spectral calculus. In the opposite direction assume \sref{hypothesis.8.33}{S8.33} and \sref{hypothesis.8.34}{S8.34} and a separate positive terminal certificate. Applying S7.30 gives $g_0\geq\rho_{\rm rev}>0$ and a simple fine vacuum. On a nonzero fine vacuum complement, inversion of $E\mapsto (1-e^{-a_{\rm cut,N}E})/a_{\rm cut,N}$ gives a Hamiltonian gap at least $-a_{\rm cut,N}^{-1}\log(1-a_{\rm cut,N}g_0)\geq\rho_{\rm rev}$. This deduction uses the transfer on the actual discarded sectors at every proper step.

\topic{guide.28}{The exact Wilson trajectory and the discarded states}
\sresult{hypothesis.8.13}{Hypothesis S8.13 (one-step coordinates on the Wilson trajectory).}
Construct, for each horizon $0\leq k\leq N$, exact block maps at spacings $a_{k,N}=L^ka_{{\rm cut},N}$ with $a_{N,N}=a_{\rm phys}$. These maps must be Borel, have finite coordinate support, commute with the relevant gauge transformations, reflections and translations, and preserve positive-time support. Any averaging or equivariant choice involved in their construction must have these properties. Start with product Haar reference measure $\rho_{0,N}$ and use its actual pushforwards $\rho_{k+1,N}=(Q_{k,N})_*\rho_{k,N}$. At each scale the Wilson measure with its required counterterms must be the exact pushed-forward measure. Its density relative to $\rho_{k,N}$ must have the conditional polymer factorization and local coordinate extraction needed for the scale recursion. Correlations induced in the reference law must satisfy the local bounds used in that extraction.

In a complete gauge-equivariant chart the coordinates must obey the three recursions of \sref{theorem.8.12}{S8.12}, with the marginal coordinate $g_k=u_{k,N}$ obtained from the finite-horizon marginal problem. The Wilson stable and large-field data are prescribed at the cutoff, and the relevant and marginal data at the physical end. One must find increasing weights comparable to $u_{k,N}^p$, $p>2$, with $1\leq s_{k+1,N}/s_{k,N}\leq\zeta<\lambda$, satisfying the product, forcing, Lipschitz, radius and strict contraction bounds of S8.12 uniformly in spatial volume, temporal extent, cutoff and depth. The choices at adjacent horizons must agree on common scales exactly or up to the propagated summable errors allowed by \sref{hypothesis.9.31}{S9.31}. That compatibility includes the state, physical time and observables on which the later comparisons are made.

\sresult{hypothesis.8.19}{Hypothesis S8.19 (large fields at successive scales).}
On those same block maps, reference measures and tuned Wilson trajectories, decompose the large-field stopping regions inside the exact integral. Their connected history activities must obey $\|L(X)\|\leq\rho^{|X|}$ with a common hierarchical-degree bound $D_*$ and $D_*^2\rho e^\alpha<1$ for some $\alpha>0$. The constants must be uniform in cutoff, volume and horizon. Summation over the decomposition must reproduce the original measure with no surviving auxiliary suppression factor.

\sresult{hypothesis.8.23}{Hypothesis S8.23 (completeness of extracted coordinates).}
At each scale the range of the equivariant localizer must contain every local gauge-invariant interaction allowed by the exact lattice symmetries whose scaling index is nonnegative. In the remaining invariant sector establish the stable propagation estimate of S8.12. A calculation in gauge-fixed coordinates must recover the exact physical recursion, with Ward or Slavnov-Taylor identities sufficient for equivariance. This condition determines whether the bare parameters used in the tuned chart exhaust the allowed relevant and marginal directions.

\sresult{hypothesis.8.33}{Hypothesis S8.33 (coercivity on the omitted physical sector).}
For the exact pullback $J_k$ on the tuned family let $\Pi_{e,k}=I-J_kJ_k^*$, with $a_{k+1}=b_ka_k$. Find $\gamma_{\rm elim}>0$ such that, whenever $\Pi_{e,k}\mathcal H_k$ is nonzero,
\begin{equation}
 a_{k+1}^{-1}\langle w,(I-T_k^{b_k})w\rangle
       \geq\gamma_{\rm elim}\|w\|^2\qquad(w\in\Pi_{e,k}\mathcal H_k).
\end{equation}
One constant must serve for all spacings, spatial volumes, depths, boundary data, large-field histories and gauge-orbit strata. Any controlled effective replacement needs an identification with these states and physical transfer operators. The matching single-slice complement and the high-sector projection of a Hamiltonian localization each require their own estimate.

\hypertarget{proof.rev.topic.5.1}{}\sresult{hypothesis.8.34}{Hypothesis S8.34 (uniform reverse transport).}
Use the same operators as in S8.13 and S8.33, a simple terminal coarse vacuum, and the transfer discrepancies in \sref{equation.7.91}{(S7.91)} at each step. Let $I_e=\{k:\Pi_{e,k}\mathcal H_k\ne0\}$. Take $\gamma_k=\gamma_{\rm elim}$ on $I_e$ and set $\gamma_k=g_{k+1}$ for the scalar recursion at every onto step. For the chosen terminal certificate and the resulting $g_{k+1}$, require $A_k>0$, $c_k^2<A_k\gamma_k$ and $\gamma_k\geq g_{k+1}$, with $A_k,c_k$ defined by \sref{equation.8.115}{(S8.115)}. For each unit vector in a nonzero omitted sector the time-normalized transfer form is at most $a_{k+1}^{-1}$ by positivity of $T_k^{b_k}$. Hence the necessary numerical window for $I_e\ne\varnothing$ is

\begin{equation*}
 \sup_{k\in I_e}g_{k+1}\leq\gamma_{\rm elim}\leq\inf_{k\in I_e}a_{k+1}^{-1}.\tag{\stagdest{equation.8.119}S8.119}\label{proof.folio:equation.8.119}
\end{equation*}
There is no restriction from an onto step. The interval gives a consistency test for the proposed constant; its nonemptiness alone supplies no coercivity.

Starting with a separately certified $g_K\geq g_{\rm term}>0$, define the $r_k$ by \sref{equation.8.120}{(S8.120)}. Require a surviving energy $\rho_{\rm rev}$ independent of cutoff, volume, depth, boundary data, strata and histories, such that

\begin{equation*}
 \left(\prod_{k=0}^{K-1}r_k\right)g_{\rm term}
 -\sum_{j=0}^{K-1}\beta_j^{\rm rev}\prod_{k=0}^{j}r_k
 \geq\rho_{\rm rev}>0\qquad\hbox{for every }K.\tag{\stagdest{equation.8.122}S8.122}\label{proof.folio:equation.8.122}
\end{equation*}
On exact pullbacks the comparison and cross discrepancies both vanish. An estimate on each proper complement remains necessary. If the entire chain is onto, only unitary equivalences occur.

\sresult{hypothesis.8.35}{Hypothesis S8.35 (auxiliary forward form comparisons).}
For the comparisons on which an already established Hamiltonian bound is transported forward, construct vacuum-preserving isometries taking the coarse form domain into the fine one. On centered vectors require
\begin{equation}
 \mathfrak t_{k+1}(u,u)\geq(1-\alpha_k)\mathfrak t_k(J_ku,J_ku)-\beta_k\|u\|^2,
 \qquad 0\leq\alpha_k\leq\tfrac12,\quad\beta_k\geq0 .
\end{equation}
Both sums of defects must be uniformly finite. If $m_{k_0}>0$ is available at the initial scale for the comparison, its admissible loss obeys

\begin{equation*}
 \sum_{k\geq k_0}\beta_k<m_{k_0}\exp\!\left(-2\sum_{k\geq k_0}\alpha_k\right).\tag{\stagdest{equation.8.124}S8.124}\label{proof.folio:equation.8.124}
\end{equation*}
A cutoff- and volume-uniform conclusion requires a uniform positive margin. Here every $\beta_k$ is a Hamiltonian-form defect in the forward comparison. The $\beta_k^{\rm rev}$ from (S8.115) have already entered (S8.122).

\endgroup
\Dtopic{full.8}{Recursion for the full effective action}
An exact renormalization step produces a marginal law and, in a convergent polymer domain, a local effective interaction.  For a general Borel block map the exact density is relative to its pushed-forward reference measure; the locality and coordinate estimates for that density and any reference-measure contribution are separate inputs.  The Yang-Mills scale index below runs from the cutoff toward a fixed physical scale on a finite horizon.  Relevant coordinates expand in this direction, while irrelevant coordinates propagate forward from the Wilson cutoff data.  Iteration through a number of scales that diverges as the ultraviolet cutoff is removed is a different problem.  The effective interaction must remain inside a closed scale-dependent function space, every relevant and marginal coordinate permitted by the exact symmetries must be extracted, the irrelevant sector must contract, large-field histories must be summable, and any comparison of physical spectral forms must have defects that are summable after physical-time normalization.  None of these conclusions follows from exact pushforward alone. The modern renormalization-group viewpoint separates a transformation into a finite-dimensional flow of relevant and marginal coordinates and an infinite-dimensional contracting remainder \cite{WilsonKogut1974}.  In lattice gauge theory, the rigorous programme of Ba\l aban further separates small-field generation of effective actions, cluster expansions, convergent renormalization expansions, and large-field localization into distinct analytic operations \cite{r15,r27,r16,r67,r17}.  The present section formulates an abstract all-scale theorem in a form adapted to the exact gauge-invariant blocking of Appendix~\ref{ch:blocking}.

The theorem is deliberately nonautonomous: the Banach spaces, localizers, linear propagators, and small parameters may depend on the scale.  This is necessary in a marginal four-dimensional problem, where the natural small parameter varies slowly along the ultraviolet trajectory.  The section proves the functional-analytic part of the construction in complete detail.  The genuinely model-dependent estimates needed to apply it to four-dimensional pure Yang-Mills theory are isolated as explicit hypotheses with full quantifiers. The spectral statement is made at the level of physical quadratic forms.  Raw eigenvalue gaps of one-step transfer operators depend on the time lattice spacing and cannot be compared across scales without normalization.  The correct comparison is a vacuum-compatible lower bound for Hamiltonian forms or for transfer forms divided by the corresponding physical time step.  The section proves a sharp iteration formula for multiplicative and additive form defects and shows why a fixed dimensionless transfer-kernel error is insufficient in a continuum construction. Let \(k\in\mathbb N_0\) denote the renormalization scale.  At scale \(k\), let
\begin{equation}
 \mathbb B_k=(B_k,E_k)
 \label{eq:ch7-block-graph}
\end{equation}
be a finite connected graph of coarse blocks.  The graph distance is denoted by \(d_k\), and its maximal vertex degree is bounded by a constant \(D_{\mathrm b}\) independent of \(k\) and of the finite volume.  A scale-\(k\) polymer is a nonempty connected subset \(X\subset B_k\).  Its cardinality and diameter are
\begin{equation}
 |X|=\#X,
 \qquad
 \operatorname{diam}_k(X)=\max_{x,y\in X}d_k(x,y).
 \label{eq:ch7-polymer-size-diameter}
\end{equation}
The family of scale-\(k\) polymers is denoted by \(\mathfrak P_k\). The local dependence of an effective interaction is encoded by a compatible system of Banach algebras.\Dtopic{technical.22}{Polymer norms and renormalization coordinates}
\begin{definition}[Compatible local Banach-algebra system]
\label{def:ch7-local-algebra-system}
For each \(X\in\mathfrak P_k\), let \(\mathscr A_k(X)\) be a unital complex Banach algebra with norm \(\|\cdot\|_{k,X}\).  If \(X\subset Z\), let
\begin{equation}
 \iota_{X,Z}:\mathscr A_k(X)\longrightarrow\mathscr A_k(Z)
 \label{eq:ch7-local-embedding}
\end{equation}
be an isometric unital algebra homomorphism.  The system is called compatible when
\begin{equation}
 \iota_{Z,W}\iota_{X,Z}=\iota_{X,W}
 \label{eq:ch7-embedding-consistency}
\end{equation}
whenever \(X\subset Z\subset W\), and when products of observables supported in \(X\) and \(Y\) are interpreted in \(\mathscr A_k(X\cup Y)\) by the embeddings in \eqref{eq:ch7-local-embedding}.
\end{definition}The principal example is the algebra of bounded continuous functions of the gauge variables in a fixed finite neighborhood of \(X\), with the uniform norm.  Analytic and differentiable polymer norms may also be used, provided the embeddings and products obey the same estimates.  Scale-dependent norms of this kind are standard in constructive renormalization and abstract polymer analysis \cite{Brydges1986,r55,r27,r16}.\begin{definition}[Polymer activity and weighted norm]
\label{def:ch7-polymer-activity}
A scale-\(k\) polymer activity is a map
\begin{equation}
 K:\mathfrak P_k\longrightarrow\bigcup_{X\in\mathfrak P_k}\mathscr A_k(X),
 \qquad
 K(X)\in\mathscr A_k(X).
 \label{eq:ch7-polymer-activity}
\end{equation}
For \(\alpha>0\) and \(\mu\ge0\), define
\begin{equation}
 w_{k,\alpha,\mu}(X)
 =\exp\!\left\{\alpha|X|+\mu\operatorname{diam}_k(X)\right\}
 \label{eq:ch7-polymer-weight}
\end{equation}
and
\begin{equation}
 \|K\|_{k,\alpha,\mu}
 =\sup_{x\in B_k}
   \sum_{\substack{X\in\mathfrak P_k\\x\in X}}
   w_{k,\alpha,\mu}(X)\|K(X)\|_{k,X}.
 \label{eq:ch7-polymer-norm}
\end{equation}
The Banach space of activities of finite norm is denoted by \(\mathcal K_{k,\alpha,\mu}\).
\end{definition}\begin{proposition}[Completeness of the activity space]
\label{prop:ch7-polymer-completeness}
For every \(k\), \(\alpha>0\), and \(\mu\ge0\), the normed space \(\mathcal K_{k,\alpha,\mu}\) is complete.
\end{proposition}\begin{proof}
Let \((K_n)_{n\ge1}\) be Cauchy in \(\mathcal K_{k,\alpha,\mu}\).  Fix \(X\in\mathfrak P_k\) and choose \(x\in X\).  From \eqref{eq:ch7-polymer-norm},
\begin{equation}
 w_{k,\alpha,\mu}(X)
 \|K_n(X)-K_m(X)\|_{k,X}
 \le \|K_n-K_m\|_{k,\alpha,\mu}.
 \label{eq:ch7-component-cauchy}
\end{equation}
Thus \((K_n(X))_n\) is Cauchy in the Banach algebra \(\mathscr A_k(X)\).  Let \(K(X)\) denote its limit.  For fixed \(x\in B_k\), Fatou's lemma for the counting measure gives
\begin{align}
 &\sum_{X\ni x}w_{k,\alpha,\mu}(X)
   \|K_n(X)-K(X)\|_{k,X} \\
 &\quad\le
 \liminf_{m\to\infty}
 \sum_{X\ni x}w_{k,\alpha,\mu}(X)
   \|K_n(X)-K_m(X)\|_{k,X}
 \le\liminf_{m\to\infty}\|K_n-K_m\|_{k,\alpha,\mu}.
 \label{eq:ch7-Fatou-completeness}
\end{align}
Taking the supremum over \(x\) shows that \(K_n\to K\) in the activity norm.  In particular, \(K\) has finite norm and belongs to \(\mathcal K_{k,\alpha,\mu}\).
\end{proof}The nonlinear part of an RG map contains products of local activities whose supports overlap.  The following elementary estimate explains the customary loss in the large-set regulator.\begin{definition}[Overlap convolution]
\label{def:ch7-overlap-convolution}
For activities \(K,L\) on \(\mathfrak P_k\), define
\begin{equation}
 (K\star L)(X)
 =\sum_{\substack{Y,Z\in\mathfrak P_k\\Y\cup Z=X,\;Y\cap Z\ne\varnothing}}
 \iota_{Y,X}K(Y)\,\iota_{Z,X}L(Z).
 \label{eq:ch7-overlap-convolution}
\end{equation}
The sum is finite because \(X\) is finite.
\end{definition}\begin{lemma}[Submultiplicativity of the polymer weight]
\label{lem:ch7-weight-submultiplicative}
If \(Y,Z\in\mathfrak P_k\) and \(Y\cap Z\ne\varnothing\), then \(Y\cup Z\) is connected and
\begin{equation}
 w_{k,\alpha,\mu}(Y\cup Z)
 \le w_{k,\alpha,\mu}(Y)w_{k,\alpha,\mu}(Z).
 \label{eq:ch7-weight-submultiplicative}
\end{equation}
\end{lemma}\begin{proof}
Connectedness follows because the two connected sets have a common vertex.  Moreover,
\begin{equation}
 |Y\cup Z|\le |Y|+|Z|.
 \label{eq:ch7-size-union}
\end{equation}
Choose \(z\in Y\cap Z\).  If \(y\in Y\) and \(x\in Z\), then
\begin{equation}
 d_k(y,x)\le d_k(y,z)+d_k(z,x)
 \le\operatorname{diam}_k(Y)+\operatorname{diam}_k(Z).
 \label{eq:ch7-diameter-union}
\end{equation}
The same bound is immediate when both points lie in the same set.  Substitution into \eqref{eq:ch7-polymer-weight} proves \eqref{eq:ch7-weight-submultiplicative}.
\end{proof}\begin{theorem}[Overlap-product estimate with regulator loss]
\label{thm:ch7-overlap-product}
Let \(0<\alpha'<\alpha\), \(\mu\ge0\), and put
\begin{equation}
 c_{\alpha-\alpha'}
 =\sup_{n\ge1}n e^{-(\alpha-\alpha')n}<\infty.
 \label{eq:ch7-cdelta}
\end{equation}
Then \(\star\) defines a continuous bilinear map
\begin{equation}
 \mathcal K_{k,\alpha,\mu}\times\mathcal K_{k,\alpha,\mu}
 \longrightarrow\mathcal K_{k,\alpha',\mu}
 \label{eq:ch7-overlap-map}
\end{equation}
with
\begin{equation}
 \|K\star L\|_{k,\alpha',\mu}
 \le 2c_{\alpha-\alpha'}
 \|K\|_{k,\alpha,\mu}\|L\|_{k,\alpha,\mu}.
 \label{eq:ch7-overlap-bound}
\end{equation}
\end{theorem}\begin{proof}
Fix \(x\in B_k\).  By the algebra norm, \cref{lem:ch7-weight-submultiplicative}, and the triangle inequality, the rooted sum defining the left-hand side is bounded by
\begin{align}
 &\sum_{\substack{Y,Z\in\mathfrak P_k\\Y\cap Z\ne\varnothing\\x\in Y\cup Z}}
 w_{k,\alpha',\mu}(Y)w_{k,\alpha',\mu}(Z)
 \|K(Y)\|_{k,Y}\|L(Z)\|_{k,Z}.
 \label{eq:ch7-overlap-root-sum}
\end{align}
The condition \(x\in Y\cup Z\) is bounded by the sum of the two conditions \(x\in Y\) and \(x\in Z\).  Consider the first.  Since intersecting \(Z\)'s contain at least one vertex of \(Y\),
\begin{align}
 &\sum_{Y\ni x}w_{k,\alpha',\mu}(Y)\|K(Y)\|_{k,Y}
   \sum_{Z:Z\cap Y\ne\varnothing}
   w_{k,\alpha',\mu}(Z)\|L(Z)\|_{k,Z} \\
 &\quad\le
 \sum_{Y\ni x}w_{k,\alpha',\mu}(Y)\|K(Y)\|_{k,Y}
 \sum_{y\in Y}\sum_{Z\ni y}
   w_{k,\alpha',\mu}(Z)\|L(Z)\|_{k,Z} \\
 &\quad\le
 \|L\|_{k,\alpha,\mu}
 \sum_{Y\ni x}|Y|w_{k,\alpha',\mu}(Y)\|K(Y)\|_{k,Y}.
 \label{eq:ch7-overlap-first-half}
\end{align}
Because
\begin{equation}
 |Y|w_{k,\alpha',\mu}(Y)
 =|Y|e^{-(\alpha-\alpha')|Y|}w_{k,\alpha,\mu}(Y)
 \le c_{\alpha-\alpha'}w_{k,\alpha,\mu}(Y),
 \label{eq:ch7-loss-absorption}
\end{equation}
this contribution is at most
\begin{equation}
 c_{\alpha-\alpha'}
 \|K\|_{k,\alpha,\mu}\|L\|_{k,\alpha,\mu}.
 \label{eq:ch7-overlap-first-bound}
\end{equation}
The contribution with \(x\in Z\) is bounded in the same way after interchanging \(K\) and \(L\).  Taking the supremum over \(x\) proves \eqref{eq:ch7-overlap-bound}.
\end{proof}The finite-dimensional coordinates that do not contract must be separated before an iteration theorem can be true.\begin{definition}[Localizer and coordinate decomposition]
\label{def:ch7-localizer}
Let \(\mathcal R_k\subset\mathcal K_{k,\alpha,\mu}\) be a finite-dimensional subspace and let
\begin{equation}
 \mathcal L_k:\mathcal K_{k,\alpha,\mu}\longrightarrow\mathcal R_k
 \label{eq:ch7-localizer}
\end{equation}
be a bounded projection.  Put
\begin{equation}
 \mathcal I_k=I-\mathcal L_k.
 \label{eq:ch7-irrelevant-projection}
\end{equation}
The range \(\mathcal R_k\) is the relevant-marginal coordinate space and \(\mathcal I_k\mathcal K_{k,\alpha,\mu}\) is the irrelevant activity space.
\end{definition}\begin{proposition}[Bounded coordinate splitting]
\label{prop:ch7-coordinate-splitting}
Every \(K\in\mathcal K_{k,\alpha,\mu}\) has the unique decomposition
\begin{equation}
 K=\mathcal L_kK+\mathcal I_kK,
 \label{eq:ch7-coordinate-splitting}
\end{equation}
with
\begin{equation}
 \|\mathcal L_kK\|_{k,\alpha,\mu}
 \le\|\mathcal L_k\|\,\|K\|_{k,\alpha,\mu},
 \qquad
 \|\mathcal I_kK\|_{k,\alpha,\mu}
 \le(1+\|\mathcal L_k\|)\|K\|_{k,\alpha,\mu}.
 \label{eq:ch7-coordinate-bounds}
\end{equation}
\end{proposition}\begin{proof}
Equation \eqref{eq:ch7-coordinate-splitting} follows from the definition of \(\mathcal I_k\).  Since \(\mathcal L_k^2=\mathcal L_k\), one has \(\mathcal L_k\mathcal I_k=0\).  If \(v\in\operatorname{Ran}\mathcal L_k\cap\operatorname{Ran}\mathcal I_k\), then \(\mathcal L_kv=v\) because \(v\in\operatorname{Ran}\mathcal L_k\), whereas \(\mathcal L_kv=0\) because \(v\in\operatorname{Ran}\mathcal I_k\).  Hence \(v=0\), and the decomposition is unique.  The first estimate in \eqref{eq:ch7-coordinate-bounds} is the definition of the operator norm; the second follows from \(\mathcal I_k=I-\mathcal L_k\) and the triangle inequality.
\end{proof}
The exact coarse-graining theorem of Appendix~\ref{ch:blocking} gives a new local interaction whenever the conditional cluster expansion converges.  To iterate, one rescales the coarse lattice to a reference lattice and decomposes the resulting interaction by a localizer.  The marginal coordinate will be constructed in Appendix~\ref{ch:uv}; in the present section it is treated as a prescribed controlled sequence.  This separation makes the logical role of the stable-manifold argument explicit. Let \(E_k^{\mathrm u}\) be a finite-dimensional relevant coordinate space, let \(E_k^{\mathrm s}\) be a Banach space of irrelevant activities, and let \(E_k^{\mathrm L}\) be a Banach space of large-field remainders.  Set
\begin{equation}
 E_k=E_k^{\mathrm u}\oplus E_k^{\mathrm s}\oplus E_k^{\mathrm L}.
 \label{eq:ch7-coordinate-space}
\end{equation}
The letter \(g_k\) denotes a marginal parameter taking values in a fixed finite-dimensional space.  It is not included in \(E_k\) because its dynamical construction is deferred to Appendix~\ref{ch:uv}.\begin{definition}[Admissible forcing sequence]
\label{def:ch7-admissible-sequence}
Let \(s=(s_k)_{k\ge0}\) be a positive nonincreasing sequence.  For \(0\le q<1\), define
\begin{equation}
 M_q(s)
 =\sup_{n\ge1}\frac{1}{s_n}
 \left(q^ns_0+\sum_{j=0}^{n-1}q^{n-1-j}s_j\right).
 \label{eq:ch7-Mq}
\end{equation}
The sequence is called \(q\)-admissible when \(M_q(s)<\infty\).
On a finite coarse-graining horizon \(0\leq k\leq N\), an increasing array \(s_{k,N}>0\) is admissible for a mixed terminal/initial boundary problem when
\begin{equation}
 \begin{aligned}
 B_\lambda(s,N)&:=\sup_{0\leq k\leq N}\frac{\lambda^{-(N-k)}s_{N,N}+\sum_{j=k}^{N-1}\lambda^{-(j-k+1)}s_{j,N}}{s_{k,N}},\\
 M_q(s,N)&:=\max\left\{1,\sup_{1\leq n\leq N}\frac{q^ns_{0,N}+\sum_{j=0}^{n-1}q^{n-1-j}s_{j,N}}{s_{n,N}}\right\}.
 \end{aligned}
\end{equation}
are bounded uniformly in \(N\).  If \(1\leq s_{k+1,N}/s_{k,N}\leq\zeta<\lambda\), then
\begin{equation}
 B_\lambda(s,N)\leq1+\frac1{\lambda-\zeta},
 \qquad M_q(s,N)\leq1+\frac1{1-q}.
\end{equation}
Indeed, \(s_{j,N}/s_{k,N}\leq\zeta^{j-k}\) bounds the backward convolution by \((\lambda-\zeta)^{-1}\) and its terminal term by one; monotonicity bounds the forward convolution by \((1-q)^{-1}\) and its initial term by one.  These finite-horizon conditions do not alter the nonincreasing-weight infinite-horizon definition.
\end{definition}\begin{lemma}[Polynomially decaying sequences are admissible]
\label{lem:ch7-polynomial-admissible}
Let \(p>0\), \(s_k=(1+k)^{-p}\), and \(0\le q<1\).  Then \(s\) is \(q\)-admissible.
\end{lemma}\begin{proof}
When \(q=0\), the convention \(0^0=1\) in the convolution in \eqref{eq:ch7-Mq} leaves only the term \(j=n-1\).  Hence
\begin{equation}
 \frac{1}{s_n}\sum_{j=0}^{n-1}0^{n-1-j}s_j
 =\frac{s_{n-1}}{s_n}
 =\left(\frac{n+1}{n}\right)^p
 \le2^p,
 \label{eq:ch7-qzero-admissible}
\end{equation}
and the claim follows.  Assume henceforth that \(0<q<1\).  The sequence \(q^n/s_n=q^n(1+n)^p\) is bounded because exponential decay dominates polynomial growth.  The case \(n=1\) in the convolution is bounded directly.  For \(n\ge2\), split the sum at \(\lfloor n/2\rfloor\).  If \(0\le j\le n/2\), then \(q^{n-1-j}\le q^{n/2-1}\) and \(s_j\le1\), hence
\begin{equation}
 \frac1{s_n}\sum_{0\le j\le n/2}q^{n-1-j}s_j
 \le (1+n)^p(n+1)q^{n/2-1}.
 \label{eq:ch7-polynomial-first-half}
\end{equation}
The right-hand side is uniformly bounded in \(n\), again because exponential decay dominates polynomial growth.  If \(n/2<j\le n-1\), then
\begin{equation}
 \frac{s_j}{s_n}
 =\left(\frac{1+n}{1+j}\right)^p\le2^p.
 \label{eq:ch7-polynomial-ratio}
\end{equation}
Consequently,
\begin{equation}
 \frac1{s_n}\sum_{n/2<j<n}q^{n-1-j}s_j
 \le2^p\sum_{r=0}^{\infty}q^r
 =\frac{2^p}{1-q}.
 \label{eq:ch7-polynomial-second-half}
\end{equation}
Together with the bound on \(q^ns_0/s_n\), these estimates prove \(M_q(s)<\infty\).
\end{proof}For \(z=(z_k)_{k\ge0}\), with \(z_k=(r_k,K_k,L_k)\in E_k\), define
\begin{equation}
 \|z\|_s
 =\sup_{k\ge0}s_k^{-1}
   \max\{\|r_k\|,\|K_k\|,\|L_k\|\}.
 \label{eq:ch7-sequence-norm}
\end{equation}
The space of sequences of finite norm is a Banach space, denoted by \(\mathbb X_s\). The linear part of the RG is described by bounded maps
\begin{equation}
 A_k:E_k^{\mathrm u}\to E_{k+1}^{\mathrm u},
 \qquad
 C_k:E_k^{\mathrm s}\to E_{k+1}^{\mathrm s},
 \qquad
 D_k:E_k^{\mathrm L}\to E_{k+1}^{\mathrm L}.
 \label{eq:ch7-linear-RG-maps}
\end{equation}
The maps \(A_k\) are assumed to be bounded linear isomorphisms; the stable maps \(C_k\) and large-field maps \(D_k\) need only be bounded.  For \(j\ge k\), write
\begin{equation}
 A_{k:j}^{-1}=A_k^{-1}A_{k+1}^{-1}\cdots A_j^{-1},
 \label{eq:ch7-backward-propagator}
\end{equation}
while, for \(n>j\), write
\begin{equation}
 C_{n-1:j}=C_{n-1}C_{n-2}\cdots C_j,
 \qquad
 D_{n-1:j}=D_{n-1}D_{n-2}\cdots D_j.
 \label{eq:ch7-forward-propagators}
\end{equation}
Empty products are identities.\begin{definition}[Controlled nonautonomous RG data]
\label{def:ch7-controlled-RG-data}
Fix \(\lambda>1\), \(q_{\mathrm s},q_{\mathrm L}\in[0,1)\), and a forcing sequence \(s\) that is both \(q_{\mathrm s}\)- and \(q_{\mathrm L}\)-admissible.  Controlled RG data consist of the linear maps in \eqref{eq:ch7-linear-RG-maps} satisfying
\begin{equation}
 \|A_{k:j}^{-1}\|\le\lambda^{-(j-k+1)},
 \qquad
 \|C_{n-1:j}\|\le q_{\mathrm s}^{n-j},
 \qquad
 \|D_{n-1:j}\|\le q_{\mathrm L}^{n-j},
 \label{eq:ch7-propagator-bounds}
\end{equation}
and nonlinear maps
\begin{align}
 F_k&:E_k\times\mathcal G_k\to E_{k+1}^{\mathrm u},
 \label{eq:ch7-F-map}\\
 N_k&:E_k\times\mathcal G_k\to E_{k+1}^{\mathrm s},
 \label{eq:ch7-N-map}\\
 M_k&:E_k\times\mathcal G_k\to E_{k+1}^{\mathrm L},
 \label{eq:ch7-M-map}
\end{align}
where \(\mathcal G_k\) is the prescribed marginal-coordinate domain.
\end{definition}Given a marginal sequence \(g=(g_k)\), the desired orbit satisfies
\begin{align}
 r_{k+1}&=A_kr_k+F_k(r_k,K_k,L_k;g_k),
 \label{eq:ch7-relevant-recursion}\\
 K_{k+1}&=C_kK_k+N_k(r_k,K_k,L_k;g_k),
 \label{eq:ch7-irrelevant-recursion}\\
 L_{k+1}&=D_kL_k+M_k(r_k,K_k,L_k;g_k).
 \label{eq:ch7-large-recursion}
\end{align}
The relevant recursion is expanding forward and must therefore be solved by a backward boundary condition.  The next theorem is a nonautonomous graph-transform result with explicit constants.\begin{theorem}[Backward tuning and all-scale closure in mixed hyperbolic coordinates]
\label{thm:rg-closure}
Let controlled RG data be given as in \cref{def:ch7-controlled-RG-data}.  Fix initial stable data \(K_0\in E_0^{\mathrm s}\) and \(L_0\in E_0^{\mathrm L}\), and a marginal sequence \(g_k\in\mathcal G_k\).  Assume that there are nonnegative constants \(f_0,n_0,m_0,\ell_F,\ell_N,\ell_M\) and a radius \(R>0\) such that, whenever \(\|z\|_s,\|\widetilde z\|_s\le R\),
\begin{align}
 \|F_k(0;g_k)\|&\le f_0s_k,
 &\|F_k(z_k;g_k)-F_k(\widetilde z_k;g_k)\|
 &\le\ell_Fs_k\|z-\widetilde z\|_s,
 \label{eq:ch7-F-bounds}\\
 \|N_k(0;g_k)\|&\le n_0s_k,
 &\|N_k(z_k;g_k)-N_k(\widetilde z_k;g_k)\|
 &\le\ell_Ns_k\|z-\widetilde z\|_s,
 \label{eq:ch7-N-bounds}\\
 \|M_k(0;g_k)\|&\le m_0s_k,
 &\|M_k(z_k;g_k)-M_k(\widetilde z_k;g_k)\|
 &\le\ell_Ms_k\|z-\widetilde z\|_s.
 \label{eq:ch7-M-bounds}
\end{align}
Suppose
\begin{equation}
 \|K_0\|\le\kappa_0s_0,
 \qquad
 \|L_0\|\le\ell_0s_0,
 \label{eq:ch7-initial-stable-bounds}
\end{equation}
and define
\begin{align}
 \Upsilon
 &=\max\left\{
 \frac{\ell_F}{\lambda-1},
 M_{q_{\mathrm s}}(s)\ell_N,
 M_{q_{\mathrm L}}(s)\ell_M
 \right\},
 \label{eq:ch7-contraction-constant}\\
 R_0
 &=\max\left\{
 \frac{f_0}{\lambda-1},
 M_{q_{\mathrm s}}(s)(\kappa_0+n_0),
 M_{q_{\mathrm L}}(s)(\ell_0+m_0)
 \right\}.
 \label{eq:ch7-inhomogeneous-radius}
\end{align}
If
\begin{equation}
 \Upsilon<1,
 \qquad
 \frac{R_0}{1-\Upsilon}\le R,
 \label{eq:ch7-contraction-smallness}
\end{equation}
then there is a unique sequence \(z=(r,K,L)\in\mathbb X_s\) with \(\|z\|_s\le R\), initial data \((K_0,L_0)\), and
\begin{equation}
 \lim_{k\to\infty}\lambda^{-k}\|r_k\|=0,
 \label{eq:ch7-relevant-boundary-condition}
\end{equation}
that solves \eqref{eq:ch7-relevant-recursion}-\eqref{eq:ch7-large-recursion}.  Moreover,
\begin{equation}
 \|z\|_s\le\frac{R_0}{1-\Upsilon}.
 \label{eq:ch7-trajectory-bound}
\end{equation}
The initial relevant coordinate \(r_0\) is uniquely determined by \((K_0,L_0,g)\).
There is also a finite-horizon version with the same recursions and estimates restricted to \(k<N\), the weighted norm \(\|z\|_{s,N}=\max_{0\leq k\leq N}s_{k,N}^{-1}\max\{\|r_k\|,\|K_k\|,\|L_k\|\}\), initial data \((K_0,L_0)\), and fixed terminal data \(r_N=r_{\mathrm{phys},N}\).  For this boundary problem use the admissible array of Definition~\ref{def:ch7-admissible-sequence}, suppose \(\|r_{\mathrm{phys},N}\|\leq\tau_0s_{N,N}\), and replace the constants by
\begin{equation}
 \Upsilon_N=\max\{B_\lambda(s,N)\ell_F,M_{q_{\mathrm s}}(s,N)\ell_N,M_{q_{\mathrm L}}(s,N)\ell_M\},
\end{equation}
\begin{equation}
 R_{0,N}=\max\{B_\lambda(s,N)(\tau_0+f_0),M_{q_{\mathrm s}}(s,N)(\kappa_0+n_0),M_{q_{\mathrm L}}(s,N)(\ell_0+m_0)\}.
\end{equation}
If \(\sup_N\Upsilon_N<1\) and \(\sup_N R_{0,N}/(1-\Upsilon_N)<R\), there is a unique solution in the radius-\(R\) ball for each \(N\), with \(\|z\|_{s,N}\leq R_{0,N}/(1-\Upsilon_N)\).  Its stable and large-field data are at the cutoff, its relevant boundary data are at the physical endpoint, and no inverse irrelevant map is required.  Compatibility of the solutions for different \(N\) is a separate requirement, not a consequence of existence on each horizon.
\end{theorem}\begin{proof}
For a sequence \(z\in\mathbb X_s\), define \(\mathcal Tz\) by
\begin{align}
 (\mathcal Tz)^{\mathrm u}_k
 &=-\sum_{j=k}^{\infty}
   A_{k:j}^{-1}F_j(z_j;g_j),
 \label{eq:ch7-T-relevant}\\
 (\mathcal Tz)^{\mathrm s}_n
 &=C_{n-1:0}K_0
   +\sum_{j=0}^{n-1}C_{n-1:j+1}N_j(z_j;g_j),
 \qquad n\ge1,
 \label{eq:ch7-T-stable}\\
 (\mathcal Tz)^{\mathrm L}_n
 &=D_{n-1:0}L_0
   +\sum_{j=0}^{n-1}D_{n-1:j+1}M_j(z_j;g_j),
 \qquad n\ge1,
 \label{eq:ch7-T-large}
\end{align}
with \((\mathcal Tz)^{\mathrm s}_0=K_0\) and \((\mathcal Tz)^{\mathrm L}_0=L_0\).  The first series converges absolutely.  Indeed, since \(s_j\le s_k\) for \(j\ge k\), \eqref{eq:ch7-propagator-bounds} and \eqref{eq:ch7-F-bounds} give
\begin{align}
 \sum_{j=k}^{\infty}
 \|A_{k:j}^{-1}F_j(z_j;g_j)\|
 &\le(f_0+\ell_FR)s_k
 \sum_{r=1}^{\infty}\lambda^{-r} \\
 &=\frac{f_0+\ell_FR}{\lambda-1}s_k.
 \label{eq:ch7-backward-series-bound}
\end{align}
Thus \(\mathcal T\) maps the radius-\(R\) ball into \(\mathbb X_s\). The inhomogeneous part of the relevant component satisfies
\begin{equation}
 \sup_k s_k^{-1}\|(\mathcal T0)^{\mathrm u}_k\|
 \le\frac{f_0}{\lambda-1}.
 \label{eq:ch7-T0-relevant}
\end{equation}
For the stable component, \eqref{eq:ch7-propagator-bounds}, \eqref{eq:ch7-N-bounds}, and \cref{def:ch7-admissible-sequence} imply
\begin{align}
 s_n^{-1}\|(\mathcal T0)^{\mathrm s}_n\|
 &\le s_n^{-1}
 \left(q_{\mathrm s}^n\kappa_0s_0
 +n_0\sum_{j=0}^{n-1}q_{\mathrm s}^{n-1-j}s_j\right) \\
 &\le M_{q_{\mathrm s}}(s)(\kappa_0+n_0).
 \label{eq:ch7-T0-stable}
\end{align}
The corresponding large-field estimate is
\begin{equation}
 \sup_n s_n^{-1}\|(\mathcal T0)^{\mathrm L}_n\|
 \le M_{q_{\mathrm L}}(s)(\ell_0+m_0).
 \label{eq:ch7-T0-large}
\end{equation}
Consequently,
\begin{equation}
 \|\mathcal T0\|_s\le R_0.
 \label{eq:ch7-T0-bound}
\end{equation}Let \(z,\widetilde z\) lie in the radius-\(R\) ball.  The relevant component obeys
\begin{align}
 s_k^{-1}\|(\mathcal Tz-\mathcal T\widetilde z)^{\mathrm u}_k\|
 &\le\ell_F\|z-\widetilde z\|_s
 \sum_{r=1}^{\infty}\lambda^{-r}
 =\frac{\ell_F}{\lambda-1}\|z-\widetilde z\|_s.
 \label{eq:ch7-T-Lipschitz-relevant}
\end{align}
The stable and large-field components satisfy
\begin{align}
 \sup_n s_n^{-1}
 \|(\mathcal Tz-\mathcal T\widetilde z)^{\mathrm s}_n\|
 &\le M_{q_{\mathrm s}}(s)\ell_N\|z-\widetilde z\|_s,
 \label{eq:ch7-T-Lipschitz-stable}\\
 \sup_n s_n^{-1}
 \|(\mathcal Tz-\mathcal T\widetilde z)^{\mathrm L}_n\|
 &\le M_{q_{\mathrm L}}(s)\ell_M\|z-\widetilde z\|_s.
 \label{eq:ch7-T-Lipschitz-large}
\end{align}
Hence
\begin{equation}
 \|\mathcal Tz-\mathcal T\widetilde z\|_s
 \le\Upsilon\|z-\widetilde z\|_s.
 \label{eq:ch7-T-contraction}
\end{equation}
The estimates \eqref{eq:ch7-T0-bound} and \eqref{eq:ch7-T-contraction} show that \(\mathcal T\) maps the closed ball of radius \(R_0/(1-\Upsilon)\) into itself and is a contraction there.  The Banach fixed-point theorem gives a unique fixed point satisfying \eqref{eq:ch7-trajectory-bound}. It remains to verify the recursions.  From \eqref{eq:ch7-T-relevant},
\begin{align}
 A_kr_k
 &=-F_k(z_k;g_k)
   -\sum_{j=k+1}^{\infty}A_{k+1:j}^{-1}F_j(z_j;g_j)
 =-F_k(z_k;g_k)+r_{k+1},
 \label{eq:ch7-relevant-fixed-point-recurrence}
\end{align}
which is \eqref{eq:ch7-relevant-recursion}.  The other two recursions follow by separating the last factor in \eqref{eq:ch7-T-stable} and \eqref{eq:ch7-T-large}.  Equation \eqref{eq:ch7-relevant-boundary-condition} follows from \(\|r_k\|\le Rs_k\le Rs_0\). Conversely, suppose a bounded solution of the recursions satisfies \eqref{eq:ch7-relevant-boundary-condition}.  Iterating the relevant recursion backward from scale \(n\) gives
\begin{equation}
 r_k=A_{k:n-1}^{-1}r_n
 -\sum_{j=k}^{n-1}A_{k:j}^{-1}F_j(z_j;g_j).
 \label{eq:ch7-backward-iteration}
\end{equation}
The first term tends to zero by \eqref{eq:ch7-propagator-bounds} and \eqref{eq:ch7-relevant-boundary-condition}; the sum converges to \eqref{eq:ch7-T-relevant}.  Forward iteration gives the remaining fixed-point formulas.  Hence every admissible solution is the unique fixed point of \(\mathcal T\), proving uniqueness of the orbit and of \(r_0\).
For the finite-horizon problem replace the relevant component of \(\mathcal T\) by
\begin{equation}
 (\mathcal T_Nz)^{\mathrm u}_k=A_{k:N-1}^{-1}r_{\mathrm{phys},N}-\sum_{j=k}^{N-1}A_{k:j}^{-1}F_j(z_j;g_{j,N}),\qquad 0\leq k\leq N,
\end{equation}
where the terminal empty product is the identity.  Keep the two forward components with their sums truncated at \(n\leq N\) and their initial data at \(0\).  The Green bounds in Definition~\ref{def:ch7-admissible-sequence} give \(\|\mathcal T_N0\|_{s,N}\leq R_{0,N}\) and \(\|\mathcal T_Nz-\mathcal T_N\widetilde z\|_{s,N}\leq\Upsilon_N\|z-\widetilde z\|_{s,N}\).  Thus the map is a contraction of the radius-\(R\) ball into its interior.  Subtraction of adjacent finite sums verifies the recursions and both boundary conditions.  Every solution has these finite variation-of-constants formulas, so fixed-point uniqueness is solution uniqueness.  The estimates are uniform in \(N\), but comparing distinct horizons requires the separately specified compatibility.
\end{proof}The preceding theorem is abstract.  Its application to a concrete gauge theory requires the exact one-step RG map to obey the stated estimates in a scale-dependent analytic polymer norm.\begin{hypothesis}[Yang-Mills one-step coordinate estimates]
\label{hyp:ch7-YM-one-step}
\begingroup{}
For every cutoff depth \(N\), let \(a_{k,N}=L^ka_{\mathrm{cut},N}\), \(a_{N,N}=a_{\mathrm{phys}}\), and \(0\leq k\leq N\).  Let \(\rho_{0,N}=m_{\mathbb L_{0,N}}\) and \(\rho_{k+1,N}=(Q_{k,N})_*\rho_{k,N}\), where the specified exact block maps are Borel, have finite coordinate support, are gauge, reflection, and translation covariant, and preserve the positive-time algebra.  They may be averaged maps, but their construction, including any measurable equivariant selection, is part of this hypothesis.  Each effective measure is the exact pushed-forward Wilson and required-counterterm measure, with its density relative to \(\rho_{k,N}\).  That density admits the local interaction, conditional polymer factorization, and Banach-space coordinate extraction needed by Theorem~\ref{thm:one-step-rg}; any correlated reference-measure contribution required by the one-step coordinates satisfies the same stated local bounds.  Neither these properties nor locality of the reference measures is inferred from exact pushforward.
After rescaling and extraction by a complete gauge-equivariant localizer, the coordinates \((r_{k,N},u_{k,N},K_{k,N},L_{k,N})\) obey \eqref{eq:ch7-relevant-recursion}-\eqref{eq:ch7-large-recursion} with the finite-horizon index convention and \(g_k=u_{k,N}\).  The relevant block expands in this coarse-graining direction, while the irrelevant and large-field data at \(k=0\) are fixed by the Wilson family and required counterterms.  Relevant data are prescribed at \(k=N\).  The marginal recursion and its terminal target are those of Appendix~\ref{ch:uv}, not the forward ultraviolet recursion of the abstract infinite-horizon theorem.  There are increasing weights \(s_{k,N}\), uniformly comparable to \(u_{k,N}^{p}\) for a fixed \(p>2\), which may be chosen from the fixed terminal envelope used there, with \(1\leq s_{k+1,N}/s_{k,N}\leq\zeta<\lambda\).  The bounds \eqref{eq:ch7-propagator-bounds} and \eqref{eq:ch7-F-bounds}-\eqref{eq:ch7-M-bounds}, the initial and terminal bounds, and the strict finite-horizon contraction condition of Theorem~\ref{thm:rg-closure} hold with constants independent of spatial volume, temporal extent, cutoff, and depth.  The tuned finite-horizon families satisfy the exact projective compatibility or the quantitatively summable compatibility defect required in Appendix~\ref{ch:uv}.  A compatibility defect is admissible only with explicit propagated bounds for the observable, state, and physical-form identifications used subsequently.
\endgroup{}
\end{hypothesis}The hypothesis is not a reformulation of the conclusion.  It is a finite list of one-step analytic estimates.  Its difficult content is the verification of uniform small-field bounds, complete coordinate extraction, and a large-field remainder norm in the non-Abelian gauge model.  The works \cite{r15,r27,r16} provide the closest rigorous precedent, but the precise physical and spectral compatibility demanded here requires a separate verification.
Large-field regions cannot be removed by multiplying the measure by an auxiliary cutoff.  They must be decomposed, estimated, and summed inside the exact theory.  A convenient bookkeeping device is the graph of blocks at all scales. Assume that each block of \(\mathbb B_{k+1}\) has at most \(b_*\) children in \(\mathbb B_k\), and each fine block has a unique parent.  Define the hierarchical graph \(\mathbb H_N\) with vertex set
\begin{equation}
 V(\mathbb H_N)=\{(k,x):0\le k\le N,\;x\in B_k\}.
 \label{eq:ch7-hierarchical-vertices}
\end{equation}
Two vertices are adjacent when they are nearest neighbors in the same block graph or when one is the parent of the other.\Dtopic{technical.23}{Large-field histories and gauge identities}
\begin{lemma}[Uniform degree of the hierarchical graph]
\label{lem:ch7-hierarchical-degree}
If every \(\mathbb B_k\) has maximal degree at most \(D_{\mathrm b}\), then \(\mathbb H_N\) has maximal degree at most
\begin{equation}
 D_*=D_{\mathrm b}+b_*+1,
 \label{eq:ch7-hierarchical-degree}
\end{equation}
independently of \(N\) and the finite volume.
\end{lemma}\begin{proof}
A vertex has at most \(D_{\mathrm b}\) neighbors at its own scale, at most \(b_*\) children, and at most one parent.  Summing these possibilities gives \eqref{eq:ch7-hierarchical-degree}.
\end{proof}\begin{definition}[Large-field history polymer]
\label{def:ch7-history-polymer}
A large-field history polymer is a nonempty finite connected set \(\mathfrak X\subset V(\mathbb H_N)\).  Its activity is a local function \(\mathcal L(\mathfrak X)\) of the field variables in the corresponding multiscale neighborhood.  The activity is said to have penalty \(\rho\in(0,1)\) when
\begin{equation}
 \|\mathcal L(\mathfrak X)\|\le\rho^{|\mathfrak X|}
 \label{eq:ch7-history-penalty}
\end{equation}
for every history polymer.
\end{definition}\begin{lemma}[Connected-set count on a bounded-degree graph]
\label{lem:ch7-history-count}
Let \(\mathbb G\) be a graph of maximal degree \(D\ge1\).  The number of connected vertex sets of cardinality \(n\) containing a prescribed vertex is at most
\begin{equation}
 D^{2(n-1)}.
 \label{eq:ch7-history-count}
\end{equation}
\end{lemma}\begin{proof}
Every connected set of cardinality \(n\) contains a spanning tree rooted at the prescribed vertex.  A depth-first traversal of that tree is a walk of length \(2(n-1)\) beginning at the root and visiting all vertices of the set.  At each step there are at most \(D\) choices.  The map from such walks to their visited sets is surjective, proving the estimate.
\end{proof}\begin{theorem}[Uniform summability of large-field histories]
\label{thm:large-fields}
Let \(\mathcal L\) be a family of history activities on \(\mathbb H_N\) satisfying \eqref{eq:ch7-history-penalty}.  If \(\alpha\ge0\) and
\begin{equation}
 q_{\mathrm L}=D_*^2\rho e^\alpha<1,
 \label{eq:ch7-large-field-q}
\end{equation}
then, for every scale-decorated block \(v\in V(\mathbb H_N)\),
\begin{equation}
 \sum_{\mathfrak X\ni v}
 e^{\alpha|\mathfrak X|}\|\mathcal L(\mathfrak X)\|
 \le\frac{\rho e^\alpha}{1-q_{\mathrm L}}.
 \label{eq:ch7-large-field-sum}
\end{equation}
The estimate is independent of \(N\), the number of completed scales, and the finite volume.  If \(S\subset V(\mathbb H_N)\) is finite, then
\begin{equation}
 \sum_{\mathfrak X:\mathfrak X\cap S\ne\varnothing}
 e^{\alpha|\mathfrak X|}\|\mathcal L(\mathfrak X)\|
 \le |S|\frac{\rho e^\alpha}{1-q_{\mathrm L}}.
 \label{eq:ch7-large-field-support-sum}
\end{equation}
\end{theorem}\begin{proof}
By \cref{lem:ch7-hierarchical-degree,lem:ch7-history-count}, the number of history polymers of size \(n\) containing \(v\) is at most \(D_*^{2(n-1)}\).  Hence
\begin{align}
 \sum_{\mathfrak X\ni v}
 e^{\alpha|\mathfrak X|}\|\mathcal L(\mathfrak X)\|
 &\le\sum_{n\ge1}D_*^{2(n-1)}(\rho e^\alpha)^n \\
 &=\frac{\rho e^\alpha}{1-D_*^2\rho e^\alpha},
 \label{eq:ch7-large-field-geometric-series}
\end{align}
which is \eqref{eq:ch7-large-field-sum}.  Summing this rooted estimate over \(v\in S\) gives \eqref{eq:ch7-large-field-support-sum}; multiple counting only enlarges the bound.
\end{proof}\begin{corollary}[Uniform local absolute convergence of the history expansion]
\label{cor:ch7-history-convergence}
Under the assumptions of \cref{thm:large-fields} with common constants, let the local scale support satisfy \(|S|\le M\) uniformly in volume and RG depth.  Suppose the expansion has connected contributions \(F_{\mathfrak X}\) indexed by histories meeting \(S\), with
\begin{equation}
 \|F_{\mathfrak X}\|\le e^{\alpha|\mathfrak X|}\|\mathcal L(\mathfrak X)\|
\end{equation}
for each such history.  The expansion converges absolutely and uniformly in the finite volume and in the number of RG scales under truncation by history size.  More precisely, for every integer \(K\ge0\),
\begin{equation}
 \sum_{\mathfrak X:\mathfrak X\cap S\ne\varnothing,\ |\mathfrak X|>K}
 \|F_{\mathfrak X}\|
 \le M\frac{\rho e^\alpha}{1-q_{\mathrm L}}q_{\mathrm L}^{K}.
\end{equation}
\end{corollary}\begin{proof}
Sum the rooted majorants in \eqref{eq:ch7-large-field-geometric-series} from \(n=K+1\) onwards over the roots in \(S\).  This gives the displayed estimate, which tends to zero uniformly.  The norm of the truncation error is bounded by the same tail by the triangle inequality.
\end{proof}The nontrivial gauge-theory task is to derive the penalty \eqref{eq:ch7-history-penalty} from the Wilson action and the exact effective interactions.  Ba\l aban's large-field renormalization operations were designed precisely to localize and exponentiate such exceptional regions \cite{r67,r17}.  The following hypothesis records the estimate needed in the present normalization.\begin{hypothesis}[Gauge-theory large-field activity estimate]
\label{hyp:ch7-YM-large-field}
For the exact four-dimensional gauge-theory RG, using the same block maps, pushed-forward reference measures, and tuned finite-horizon Wilson family as in Hypothesis~\ref{hyp:ch7-YM-one-step}, there is a gauge-invariant stopping-region decomposition whose connected multiscale history activities satisfy \eqref{eq:ch7-history-penalty} with constants \(\rho\) and \(D_*\) independent of volume, ultraviolet cutoff, and total RG depth, and such that \eqref{eq:ch7-large-field-q} holds for some \(\alpha>0\).  The decomposition is an identity inside the original measure and introduces no auxiliary factor that survives after summation.
\end{hypothesis}
Exact gauge covariance is preserved by pushforward, as proved in Appendix~\ref{ch:blocking}.  Coordinate extraction must preserve it as well.  The following statements are elementary but important: symmetry breaking cannot be controlled by estimating a term that should have been identically absent. Let \(\mathscr G_k\) be a group acting isometrically on the scale-\(k\) activity space through operators \(U_k(g)\).  Let \(\pi_k:\mathscr G_k\to\mathscr G_{k+1}\) be the induced coarse gauge transformation.\begin{definition}[Equivariant RG map and equivariant localizer]
\label{def:ch7-equivariant-RG}
An RG map \(\mathscr R_k\) is gauge equivariant when
\begin{equation}
 \mathscr R_k\bigl(U_k(g)K\bigr)
 =U_{k+1}(\pi_k g)\mathscr R_k(K)
 \label{eq:ch7-RG-equivariance}
\end{equation}
for every \(g\in\mathscr G_k\).  A localizer \(\mathcal L_k\) is equivariant when
\begin{equation}
 \mathcal L_kU_k(g)=U_k(g)\mathcal L_k.
 \label{eq:ch7-localizer-equivariance}
\end{equation}
\end{definition}\begin{proposition}[Invariant activities remain invariant]
\label{prop:ch7-invariant-subspace}
If \(\mathscr R_k\) is gauge equivariant and \(K\) is \(\mathscr G_k\)-invariant, then \(\mathscr R_k(K)\) is invariant under the image \(\pi_k(\mathscr G_k)\).  If \(\pi_k\) is surjective, the image is fully \(\mathscr G_{k+1}\)-invariant.
\end{proposition}\begin{proof}
For every \(g\in\mathscr G_k\), invariance gives \(U_k(g)K=K\).  Applying \eqref{eq:ch7-RG-equivariance} yields
\begin{equation}
 U_{k+1}(\pi_kg)\mathscr R_k(K)
 =\mathscr R_k(U_k(g)K)
 =\mathscr R_k(K).
 \label{eq:ch7-invariance-proof}
\end{equation}
If \(\pi_k\) is surjective, every element of \(\mathscr G_{k+1}\) occurs as \(\pi_kg\).
\end{proof}\begin{proposition}[Equivariant coordinate extraction]
\label{prop:ch7-equivariant-extraction}
If \(\mathcal L_k\) is equivariant, then both \(\operatorname{Ran}\mathcal L_k\) and \(\operatorname{Ran}\mathcal I_k\) are invariant subspaces.  If \(K\) is gauge invariant, then \(\mathcal L_kK\) and \(\mathcal I_kK\) are gauge invariant.
\end{proposition}\begin{proof}
Equation \eqref{eq:ch7-localizer-equivariance} implies
\begin{equation}
 U_k(g)\mathcal L_kK=\mathcal L_kU_k(g)K.
 \label{eq:ch7-equivariant-localizer-proof}
\end{equation}
Thus the range of \(\mathcal L_k\) is invariant.  Since \(\mathcal I_k=I-\mathcal L_k\), the same conclusion holds for \(\mathcal I_k\).  If \(U_k(g)K=K\), then \eqref{eq:ch7-equivariant-localizer-proof} gives invariance of both components.
\end{proof}Power counting and exact symmetry determine which local invariant functionals may fail to contract.  In four-dimensional non-Abelian gauge theory, proving that the chosen coordinate space is complete is a cohomological and analytic task; it is not a consequence of the abstract projection formalism.\begin{hypothesis}[Completeness of the gauge-invariant relevant-marginal coordinates]
\label{hyp:ch7-counterterm-completeness}
At every scale, the finite-dimensional range \(\mathcal R_k\) of the equivariant localizer contains every local gauge-invariant functional compatible with the exact lattice symmetries whose RG scaling index is nonnegative.  Every invariant local functional outside \(\mathcal R_k\) satisfies the stable estimate in \eqref{eq:ch7-propagator-bounds}.  If a gauge-fixed coordinate chart is used internally, the reconstructed exact map satisfies the corresponding Ward or Slavnov-Taylor identities strongly enough to imply \eqref{eq:ch7-RG-equivariance} on physical activities.
\end{hypothesis}\begin{theorem}[Gauge-identity and counterterm stability]
\label{thm:gauge-identities}
On a finite or infinite horizon assume additive gauge actions on
activities, exact gauge equivariance of every RG step, equivariance of every
localizer, surjectivity of the coarse gauge maps, and
Hypothesis~\ref{hyp:ch7-counterterm-completeness}. Starting from a
gauge-invariant effective interaction, every subsequent effective interaction,
extracted relevant-marginal activity and irrelevant remainder is gauge invariant.
Thus the counterterm, meaning the full extracted activity, is gauge invariant.
Every noncontracting local invariant direction is represented among the
extracted coordinates. For each separately recorded large-field history
activity \(H_{k,t}(K)\), assume additionally, for this conclusion alone,
that its assignment satisfies
\(H_{k,t}(U_k(g)K)=V_{k,t}(g)H_{k,t}(K)\), where \(V_{k,t}\) acts on the
activity at fixed label \(t\). Then every such history activity is gauge
invariant.
\end{theorem}\begin{proof}
Gauge invariance of the exact effective interaction is preserved by \cref{prop:ch7-invariant-subspace}.  The extracted and residual components are invariant by \cref{prop:ch7-equivariant-extraction}.  Repeating these two arguments proves invariance at every scale.  For a recorded history apply its additional intertwining identity to
the invariant interaction. Equivariance of a sum alone would allow
noninvariant summands to cancel.  Finally, the last assertion is precisely the completeness clause of Hypothesis~\ref{hyp:ch7-counterterm-completeness}: every local invariant direction that is not stable belongs to \(\mathcal R_k\).
\end{proof}\begin{remark}[Physical meaning of exact covariance]
\label{rem:ch7-gauge-fixing}
The theorem concerns an exact gauge-invariant RG.  A gauge-fixed calculation defines the same physical recursion only after the reconstruction of the invariant map and verification of the required identities.  Positivity of a Faddeev-Popov determinant or formal BRST invariance is not, by itself, a proof of that equivalence.
\end{remark}
Let \(\mathcal H_k\) be Hilbert spaces with normalized vacuum vectors \(\Omega_k\), vacuum projections \(P_k=|\Omega_k\rangle\langle\Omega_k|\), and closed nonnegative quadratic forms \(\mathfrak t_k\).  The intended application is the physical Hamiltonian form or a time-normalized transfer form arising from a reflection-positive transfer construction \cite{r11,r12}; the general correspondence between closed nonnegative forms and self-adjoint operators is supplied by the first representation theorem \cite{Kato1995,FukushimaOshimaTakeda2011}.  The comparison maps must transport the vacuum exactly.\Dtopic{technical.24}{Spectral comparison along the blocking trajectory}
\begin{definition}[Vacuum-compatible form comparison]
\label{def:ch7-form-comparison}
A map \(J_k:\mathcal H_{k+1}\to\mathcal H_k\) is vacuum compatible when it is an isometry and
\begin{equation}
 J_k\Omega_{k+1}=\Omega_k.
 \label{eq:ch7-vacuum-compatible}
\end{equation}
Suppose \(J_k\operatorname{Dom}\mathfrak t_{k+1}\subset\operatorname{Dom}\mathfrak t_k\).  A pair \((\alpha_k,\beta_k)\), with \(0\le\alpha_k<1\) and \(\beta_k\ge0\), is a form defect when
\begin{equation}
 \mathfrak t_{k+1}(u,u)
 \ge(1-\alpha_k)\mathfrak t_k(J_ku,J_ku)
   -\beta_k\|u\|^2
 \label{eq:ch7-form-defect}
\end{equation}
for every \(u\in\operatorname{Dom}\mathfrak t_{k+1}\) orthogonal to \(\Omega_{k+1}\).
\end{definition}\begin{lemma}[Transport of vacuum projections]
\label{lem:ch7-vacuum-projection-transport}
If \(J_k\) is vacuum compatible, then
\begin{equation}
 J_kP_{k+1}=P_kJ_k,
 \label{eq:ch7-vacuum-projection-transport}
\end{equation}
and \(J_k\) maps \(\Omega_{k+1}^{\perp}\) isometrically into \(\Omega_k^{\perp}\).
\end{lemma}\begin{proof}
For \(u\in\mathcal H_{k+1}\), the isometry and \eqref{eq:ch7-vacuum-compatible} give
\begin{align}
 P_kJ_ku
 &=\langle\Omega_k,J_ku\rangle\Omega_k
 =\langle J_k\Omega_{k+1},J_ku\rangle J_k\Omega_{k+1} \\
 &=J_k\bigl(\langle\Omega_{k+1},u\rangle\Omega_{k+1}\bigr)
 =J_kP_{k+1}u.
 \label{eq:ch7-vacuum-projection-proof}
\end{align}
Thus \eqref{eq:ch7-vacuum-projection-transport} holds.  If \(u\perp\Omega_{k+1}\), then \(P_kJ_ku=J_kP_{k+1}u=0\), so \(J_ku\perp\Omega_k\).  Norm preservation is part of the definition of an isometry.
\end{proof}\begin{definition}[Form gap]
\label{def:ch7-form-gap}
The vacuum-orthogonal gap of \(\mathfrak t_k\) is
\begin{equation}
 m_k
 =\inf\left\{
 \mathfrak t_k(u,u):
 u\in\operatorname{Dom}\mathfrak t_k,
 \;u\perp\Omega_k,
 \;\|u\|=1
 \right\}.
 \label{eq:ch7-form-gap}
\end{equation}
\end{definition}\begin{theorem}[Stability under summable multiplicative and additive form defects]
\label{thm:summable-form-defects}
Suppose vacuum-compatible comparison maps and form defects are given for \(0\le k<n\).  Then
\begin{equation}
 m_n
 \ge m_0\prod_{\ell=0}^{n-1}(1-\alpha_\ell)
 -\sum_{j=0}^{n-1}\beta_j
  \prod_{\ell=j+1}^{n-1}(1-\alpha_\ell).
 \label{eq:ch7-iterated-gap}
\end{equation}
If \(0\le\alpha_k\le\tfrac12\),
\begin{equation}
 A=\sum_{k\ge0}\alpha_k<\infty,
 \qquad
 B=\sum_{k\ge0}\beta_k<e^{-2A}m_0,
 \label{eq:ch7-gap-budget}
\end{equation}
then
\begin{equation}
 \inf_{n\ge0}m_n\ge e^{-2A}m_0-B>0.
 \label{eq:ch7-uniform-gap}
\end{equation}
\end{theorem}\begin{proof}
Let \(u\in\operatorname{Dom}\mathfrak t_{k+1}\), \(u\perp\Omega_{k+1}\), and \(\|u\|=1\).  Since \(J_ku\perp\Omega_k\) and \(J_k\) is an isometry,
\begin{equation}
 \mathfrak t_k(J_ku,J_ku)\ge m_k.
 \label{eq:ch7-gap-applied}
\end{equation}
Thus \eqref{eq:ch7-form-defect} gives
\begin{equation}
 m_{k+1}\ge(1-\alpha_k)m_k-\beta_k.
 \label{eq:ch7-gap-recursion}
\end{equation}
Iterating this scalar recurrence proves \eqref{eq:ch7-iterated-gap} by induction. For \(0\le x\le1/2\), the elementary inequality \(\log(1-x)\ge-2x\) implies
\begin{equation}
 \prod_{\ell=0}^{n-1}(1-\alpha_\ell)
 \ge\exp\left(-2\sum_{\ell=0}^{n-1}\alpha_\ell\right)
 \ge e^{-2A}.
 \label{eq:ch7-product-lower-bound}
\end{equation}
Every product multiplying \(\beta_j\) in \eqref{eq:ch7-iterated-gap} is at most one.  Therefore
\begin{equation}
 m_n\ge e^{-2A}m_0-B,
 \label{eq:ch7-final-gap-bound}
\end{equation}
which is positive under \eqref{eq:ch7-gap-budget}.
\end{proof}\begin{corollary}[Positive spectral-flow gap]
\label{cor:positive-flow-gap}
Under the hypotheses of \cref{thm:summable-form-defects}, if the form \(\mathfrak t_k\) is the closed quadratic form of a nonnegative self-adjoint Hamiltonian \(H_k\), then
\begin{equation}
 \operatorname{spec}(H_k)\subset\{0\}\cup[m_*,\infty),
 \qquad
 m_*=e^{-2A}m_0-B,
 \label{eq:ch7-Hamiltonian-gap}
\end{equation}
for every \(k\), provided \(\ker H_k=\mathbb C\Omega_k\).  Consequently,
\begin{equation}
 \|e^{-tH_k}P_k^\perp\|\le e^{-m_*t},
 \qquad t\ge0.
 \label{eq:ch7-semigroup-gap}
\end{equation}
\end{corollary}\begin{proof}
The variational characterization of the bottom of the spectrum on the vacuum complement identifies \(m_k\) with the lower spectral edge of \(H_k\) there.  Equation \eqref{eq:ch7-uniform-gap} yields \eqref{eq:ch7-Hamiltonian-gap}.  The semigroup estimate follows from the spectral theorem.
\end{proof}The defect has to be measured after division by the physical time step.  This can be seen directly at the transfer-operator level.\begin{proposition}[Transfer-kernel error and physical form defect]
\label{prop:ch7-transfer-defect}
Let \(T_k\) and \(T_{k+1}\) be injective positive self-adjoint contractions with physical time steps \(a_k\) and \(a_{k+1}=b_ka_k\).  Let \(J_k:\mathcal H_{k+1}\to\mathcal H_k\) be a vacuum-compatible isometry and assume
\begin{equation}
 \|T_{k+1}-J_k^*T_k^{b_k}J_k\|\le\epsilon_k.
 \label{eq:ch7-transfer-defect}
\end{equation}
Define
\begin{align}
 \mathfrak e_{k+1}(u,u)
 &=a_{k+1}^{-1}\langle u,(I-T_{k+1})u\rangle,
 \label{eq:ch7-coarse-transfer-form}\\
 \widehat{\mathfrak e}_{k+1}(u,u)
 &=a_{k+1}^{-1}
   \langle J_ku,(I-T_k^{b_k})J_ku\rangle.
 \label{eq:ch7-exact-blocked-form}
\end{align}
Then
\begin{equation}
 \mathfrak e_{k+1}(u,u)
 \ge\widehat{\mathfrak e}_{k+1}(u,u)
  -\frac{\epsilon_k}{a_{k+1}}\|u\|^2.
 \label{eq:ch7-physical-transfer-defect}
\end{equation}
If the Hamiltonian \(H_k=-a_k^{-1}\log T_k\) has gap \(m_k\), then, for \(u\perp\Omega_{k+1}\),
\begin{equation}
 \mathfrak e_{k+1}(u,u)
 \ge\frac{1-e^{-a_{k+1}m_k}-\epsilon_k}{a_{k+1}}
 \|u\|^2.
 \label{eq:ch7-transfer-gap-defect}
\end{equation}
\end{proposition}\begin{proof}
The norm estimate in \eqref{eq:ch7-transfer-defect} gives
\begin{equation}
 \left|\langle u,(T_{k+1}-J_k^*T_k^{b_k}J_k)u\rangle\right|
 \le\epsilon_k\|u\|^2.
 \label{eq:ch7-transfer-defect-quadratic}
\end{equation}
Subtracting from \(\|u\|^2\) and dividing by \(a_{k+1}\) proves \eqref{eq:ch7-physical-transfer-defect}.  If \(u\perp\Omega_{k+1}\), then \(J_ku\perp\Omega_k\).  The spectral theorem gives
\begin{equation}
 T_k^{b_k}\le P_k+e^{-a_{k+1}m_k}P_k^\perp.
 \label{eq:ch7-fine-power-bound}
\end{equation}
Substitution into \eqref{eq:ch7-exact-blocked-form} and then \eqref{eq:ch7-physical-transfer-defect} proves \eqref{eq:ch7-transfer-gap-defect}.
\end{proof}\begin{corollary}[A fixed dimensionless error estimate does not control the continuum form]
\label{cor:ch7-fixed-defect-fails}
In the setting of \cref{prop:ch7-transfer-defect}, let
\begin{equation}
 \epsilon_k^{\min}
 =\bigl\|T_{k+1}-J_k^*T_k^{b_k}J_k\bigr\|.
 \label{eq:ch7-minimal-transfer-defect}
\end{equation}
If \(a_{k+1}=b_ka_k\), then the additive defect produced by the operator-norm comparison is exactly bounded by \(\epsilon_k^{\min}/a_{k+1}\).  Hence this comparison yields a cutoff-uniform one-step form estimate only if \(\epsilon_k^{\min}=O(a_{k+1})\) at every scale where \(a_{k+1}\downarrow0\).  A sufficient condition for a cutoff-uniform accumulated additive defect is
\begin{equation}
 \sup_{a_0>0}
 \sum_{k=0}^{N(a_0)-1}
 \frac{\epsilon_k^{\min}(a_0)}{a_{k+1}}<\infty,
 \label{eq:ch7-physical-defect-summability}
\end{equation}
with the supremum strictly smaller than the available gap budget when positivity of the final lower bound is required.
\end{corollary}\begin{proof}
The coefficient of \(\|u\|^2\) in \eqref{eq:ch7-physical-transfer-defect} is \(\epsilon_k/a_{k+1}\).  The smallest coefficient available from an operator-norm argument is obtained by taking \(\epsilon_k=\epsilon_k^{\min}\), which proves the one-step assertion.  If \(\epsilon_k^{\min}/a_{k+1}\) is not bounded, the lower estimate furnished by \eqref{eq:ch7-physical-transfer-defect} is not uniform in the cutoff.  Iterating the comparisons produces additive defects \(\beta_k=\epsilon_k^{\min}/a_{k+1}\).  Condition \eqref{eq:ch7-physical-defect-summability} is therefore sufficient for the additive series in \cref{thm:summable-form-defects} to remain uniformly finite.  The strict gap-budget requirement is exactly \eqref{eq:ch7-gap-budget} after the multiplicative defects have also been included.
\end{proof}\begingroup{}
\begin{hypothesis}[Uniform coercivity of blocking-eliminated sectors]
\label{hyp:ch7-eliminated-sector-coercivity}
The states, transfer operators, comparison isometries, and physical time steps in this hypothesis are those of the same tuned family and exact block maps specified in Hypothesis~\ref{hyp:ch7-YM-one-step}; the isometries are the associated Osterwalder-Schrader pullbacks.  Any controlled effective replacement requires a specified state and operator identification with this family.
For every reverse blocking step along the controlled gauge-theory trajectory with a nonzero eliminated sector, let
\(J_k:\mathcal H_{k+1}\to\mathcal H_k\) be the comparison isometry,
\(\Pi_{\mathrm e,k}=I-J_kJ_k^*\), and \(a_{k+1}=b_ka_k\).  There exists
\(\gamma_{\mathrm{elim}}>0\), independent of the lattice spacing, spatial volume, blocking
depth, boundary data, large-field history, and gauge-orbit stratum, such that
\begin{equation}
 \frac1{a_{k+1}}
 \langle w,(I-T_k^{b_k})w\rangle
 \geq\gamma_{\mathrm{elim}}\|w\|^2
 \qquad
 (w\in\Pi_{\mathrm e,k}\mathcal H_k).
 \label{eq:ch7-uniform-eliminated-sector-gap}
\end{equation}
This is a separate model-dependent input: it follows neither from coarse
transfer compression nor from the form-defect bounds below. For an exact pullback with a nonzero complement it remains required; when the exact pullback is onto, its eliminated-sector condition is vacuous. The complement of the single-slice embedding used at the matching scale is a separate subspace and its transfer-form estimate is specified on the conductance branch of Hypothesis~\ref{hyp:ch9-YM-matching}.  The
blocking-eliminated projection \(\Pi_{\mathrm e,k}\) is not identified with
the high-sector projection used in the later IMS-Feshbach decomposition;
such an identification would require a separate equality or comparison
theorem for those projections.
This hypothesis asserts the existence of an actual constant satisfying the eliminated-sector form estimate.  Numerical nonemptiness of the compatibility interval in \eqref{eq:ch7-YM-eliminated-window} does not prove that estimate and does not determine \(\gamma_{\mathrm{elim}}\).
\end{hypothesis}
\endgroup{}

{\begingroup{}
\begin{hypothesis}[Yang-Mills reverse-transfer package]
\label{hyp:ch7-YM-reverse-transfer-package}
This package uses the same exact block maps, pushed-forward states, Osterwalder-Schrader pullbacks, effective transfer operators, and physical time normalization as Hypotheses~\ref{hyp:ch7-YM-one-step} and~\ref{hyp:ch7-eliminated-sector-coercivity}.  No estimate for an auxiliary compression chain substitutes for an estimate for these operators.  The symbols \(\mathsf g_k\) below denote the certified form gaps of the abstract reverse-iteration formulas, and are unrelated to the marginal couplings \(u_{k,N}\).
For every reverse blocking chain \(k=0,\ldots,K-1\), the scale convention is
\begin{equation}
 J_k:\mathcal H_{k+1}\longrightarrow\mathcal H_k,
 \qquad
 a_{k+1}=b_ka_k,
 \label{eq:ch7-YM-reverse-scale-convention}
\end{equation}
so that \(k+1\) is the coarser scale and \(k\) is the finer scale.  The transfer
operators \(T_k\), normalized vacua \(\Omega_k\), and comparison isometries
\(J_k\) satisfy Definition~\ref{def:ch6-reverse-defects} at every step, and the
terminal coarse zero space is one dimensional.  Put
\begin{equation}
 \Pi_{\mathrm c,k}=J_kJ_k^*,
 \qquad
 \Pi_{\mathrm e,k}=I-\Pi_{\mathrm c,k},
 \qquad
 \epsilon_k=\|J_k^*T_k^{b_k}J_k-T_{k+1}\|,
 \qquad
 \delta_k=\|\Pi_{\mathrm c,k}T_k^{b_k}\Pi_{\mathrm e,k}\|.
 \label{eq:ch7-YM-reverse-defects}
\end{equation}
\begingroup{}%
Here \(T_k\) denotes the Osterwalder-Schrader transfer operator of the
independently specified exact or controlled effective RG theory at scale
\(k\).  For exact Osterwalder-Schrader pullbacks, Theorem~\ref{thm:ch6-transfer-intertwining} gives \(J_k^*T_k^{b_k}J_k=T_{k+1}\), and Proposition~\ref{prop:ch6-exact-spectral-splitting} gives \(\epsilon_k=\delta_k=0\), without a cyclicity assumption. A nonzero compression discrepancy arises only when the comparison uses a controlled effective theory. The conductance branch at the matching scale instead uses the single-slice isometry \(J_1\) and \(P_b=J_1^*T_K^bJ_1\); its compression discrepancy is zero by definition, while its cross defect can be nonzero. This comparison is not an exact OS pullback and does not require a unitary identification of the full matching space with the time-zero space.\endgroup{}
Let \(\gamma_k:=\gamma_{\mathrm{elim}}\) be the blocking-eliminated lower bound in
Hypothesis~\ref{hyp:ch7-eliminated-sector-coercivity} at steps with nonzero complement. Given a certified
coarse one-step form bound \(\mathsf g_{k+1}>0\), set \(\gamma_k=\mathsf g_{k+1}\) at steps with zero complement solely to evaluate the scalar formulas; no eliminated-sector estimate is imposed there. Define
\begin{equation}
 \beta_k^{\mathrm{rev}}=\frac{\epsilon_k}{a_{k+1}},
 \qquad
 A_k=\mathsf g_{k+1}-\beta_k^{\mathrm{rev}},
 \qquad
 c_k=\frac{\delta_k}{a_{k+1}}.
 \label{eq:ch7-YM-reverse-data}
\end{equation}
At every step,
\begin{equation}
 A_k>0,
 \qquad
 c_k^2<A_k\gamma_k,
 \qquad
 \gamma_k\geq \mathsf g_{k+1}.
 \label{eq:ch7-YM-reverse-positivity}
\end{equation}
\begingroup{}%
For every \(k\) with
\(\Pi_{\mathrm e,k}\mathcal H_k\neq\{0\}\) and every
\(w\in\Pi_{\mathrm e,k}\mathcal H_k\), spectral nonnegativity of
\(T_k^{b_k}\) gives
\begin{equation}
 \gamma_{\mathrm{elim}}\|w\|^2
 \leq \frac1{a_{k+1}}
 \langle w,(I-T_k^{b_k})w\rangle
 \leq \frac1{a_{k+1}}\|w\|^2.
\end{equation}
Define
\begin{equation}
 I_{\mathrm e}
 :=\{k:\Pi_{\mathrm e,k}\mathcal H_k\neq\{0\}\}.
\end{equation}
This index set concerns the preceding reverse blocking chain, not the complement of \(J_1\) at the matching scale; either can be empty while the other is nonzero. If \(I_{\mathrm e}\neq\varnothing\), simultaneous admissibility of the chain
requires
\begin{equation}
 \sup_{k\in I_{\mathrm e}}\mathsf g_{k+1}
 \leq\gamma_{\mathrm{elim}}
 \leq\inf_{k\in I_{\mathrm e}}a_{k+1}^{-1}.
 \label{eq:ch7-YM-eliminated-window}
\end{equation}
If the spacings increase along the chain and the coarsest eliminated sector
is nonzero, the right endpoint is \(a_K^{-1}\).  Compatibility at every
intermediate scale remains part of this model-dependent reverse-transfer
hypothesis.  A zero eliminated sector imposes no upper constraint; if
\(I_{\mathrm e}=\varnothing\), eliminated-sector coercivity is vacuous and
imposes no upper constraint at all.\endgroup{}
The quantities \(\lambda_k\) and \(\mathsf g_k\) are defined recursively by the exact
two-block formula \eqref{eq:ch6-reverse-chain-constants} and the exact
nonlinear scale map \eqref{eq:ch6-reverse-nonlinear-map}.  Set
\begin{equation}
 \eta_k=\frac{c_k}{\sqrt{A_k\gamma_k}}<1,
 \qquad
 r_k=1-\eta_k.
 \label{eq:ch7-YM-reverse-loss}
\end{equation}
At a step with zero complement, \(c_k=\eta_k=0\), \(r_k=1\), and the bookkeeping choice above gives \(\lambda_k=A_k\). In an exact onto step, also \(\beta_k^{\mathrm{rev}}=0\), so the nonlinear scale map transports the certified physical energy unchanged. The terminal lower bound is not supplied by this reverse-transfer hypothesis.
Let a separate terminal-gap mechanism certify a time-normalized terminal
one-step form bound
\begin{equation}
 \mathsf g_K\geq \mathsf g_{\mathrm{term}}=:\mathsf g_{\mathrm{IR}}>0.
\end{equation}

Conditional on that input, the reverse chain is uniformly admissible if there
exists \(\rho_{\mathrm{rev}}>0\), independent of the ultraviolet cutoff,
spatial volume, blocking depth, boundary data, gauge-orbit stratum, and
large-field history, such that
\begin{equation}
 \left(\prod_{k=0}^{K-1}r_k\right)\mathsf g_{\mathrm{term}}
 -
 \sum_{j=0}^{K-1}
 \left(
  \beta_j^{\mathrm{rev}}\prod_{k=0}^{j}r_k
 \right)
 \geq\rho_{\mathrm{rev}}>0
 \qquad\text{for every }K.
 \label{eq:ch7-YM-reverse-residual}
\end{equation}
Thus this hypothesis transports a separately certified terminal gap; it does
not generate or independently assume the origin of that terminal gap.
This package is model-dependent.  It supplies the compression control,
cross-sector control, and eliminated-sector coercivity required for a
coarse-to-fine conclusion; none of these follows from the one-directional
form comparison in Hypothesis~\ref{hyp:ch7-YM-spectral-flow}.  The
blocking-eliminated projections \(\Pi_{\mathrm e,k}\) are not identified with
the high-sector projection in the later IMS-Feshbach decomposition.
\end{hypothesis}
\endgroup{}}

\begin{hypothesis}[Gauge-theory physical form comparison]
\label{hyp:ch7-YM-spectral-flow}
For the exact or controlled effective gauge theories along the RG trajectory, there exist vacuum-compatible comparison maps and physical Hamiltonian forms satisfying \eqref{eq:ch7-form-defect} with
\begin{equation}
 0\le\alpha_k\le\tfrac12,
 \qquad
 \sum_{k\ge0}\alpha_k<\infty,
 \qquad
 \sum_{k\ge0}\beta_k<\infty,
 \label{eq:ch7-YM-defect-sums}
\end{equation}
where the sums are uniform in volume and ultraviolet cutoff.  The comparison maps transport the one-dimensional vacuum spaces exactly, and the total defect lies below the coercivity budget available at the first scale where a physical gap has been established.
\end{hypothesis}\begin{theorem}[Summable spectral-flow inequality]
\label{thm:spectral-flow}
Under Hypothesis~\ref{hyp:ch7-YM-spectral-flow}, a physical form gap present at some scale \(k_0\) persists at every subsequent scale whenever
\begin{equation}
 \sum_{k\ge k_0}\beta_k
 <m_{k_0}\exp\left(-2\sum_{k\ge k_0}\alpha_k\right).
 \label{eq:ch7-spectral-budget}
\end{equation}
The resulting lower bound is uniform in volume, cutoff, and RG depth.
\end{theorem}\begin{proof}
Apply \cref{thm:summable-form-defects} to the shifted sequence beginning at \(k_0\).  The hypothesis \eqref{eq:ch7-spectral-budget} is exactly the positivity condition in \eqref{eq:ch7-gap-budget}.  Uniformity follows because the quantities entering the right-hand side are uniform by Hypothesis~\ref{hyp:ch7-YM-spectral-flow}.
\end{proof}
The abstract pieces can now be assembled.  The theorem below is an actual implication with a complete proof.  Its assumptions are the concrete analytic statements that must be verified for the four-dimensional gauge-theory RG; the theorem does not identify those assumptions with established facts.\begin{definition}[Admissible all-scale RG package]
\label{def:ch7-all-scale-package}
An abstract infinite-horizon RG package consists of an exact gauge-covariant one-step map, a prescribed marginal sequence, scale-dependent polymer spaces and equivariant localizers, and the infinite-horizon hypotheses of Theorem~\ref{thm:rg-closure}.  An admissible Yang-Mills package instead consists of the tuned coherent finite-horizon family in Hypothesis~\ref{hyp:ch7-YM-one-step}, with its iterated pushed-forward reference measures and the finite-horizon contraction bounds of that theorem.  Either package additionally requires the local large-field history expansion of Theorem~\ref{thm:large-fields}, the complete invariant coordinates of Hypothesis~\ref{hyp:ch7-counterterm-completeness}, and the physical form comparisons of Hypothesis~\ref{hyp:ch7-YM-spectral-flow} on the same state and operator family.  A coarse-to-fine conclusion also requires Hypotheses~\ref{hyp:ch7-eliminated-sector-coercivity} and~\ref{hyp:ch7-YM-reverse-transfer-package}.  A finite-horizon family is not identified with the abstract infinite-horizon orbit without its stated compatibility.
\end{definition}\begin{theorem}[Conditional all-scale constructive RG theorem]
\label{thm:all-scale-rg}
\begingroup{}
Assume the exact one-step pushforward identities of Appendix~\ref{ch:blocking}, Hypotheses~\ref{hyp:ch7-YM-one-step}, \ref{hyp:ch7-YM-large-field}, \ref{hyp:ch7-counterterm-completeness}, and~\ref{hyp:ch7-YM-spectral-flow}, with the same marginal family and physical state identifications.  Then, on every finite horizon \(0\leq k\leq N\), there is a unique tuned relevant initial coordinate for the prescribed physical terminal condition and cutoff stable and large-field data.  The trajectory satisfies the finite-horizon bound of Theorem~\ref{thm:rg-closure}, uniformly in volume and depth.  Its inter-horizon compatibility is the compatibility required in Hypothesis~\ref{hyp:ch7-YM-one-step}; independent horizon-wise existence does not imply that property.  For an abstract infinite-horizon package as in Definition~\ref{def:ch7-all-scale-package}, the infinite-horizon trajectory conclusion and \eqref{eq:ch7-trajectory-bound} remain valid.  Connected large-field histories attached to a fixed local observable are absolutely summable uniformly in volume and RG depth.  Every effective interaction and extracted coordinate is gauge invariant, and every noncontracting local invariant direction is represented.  If a physical form gap \(m_{k_0}>0\) is established and \eqref{eq:ch7-spectral-budget} holds, the later scales in the specified horizon have a common positive lower bound and their vacuum-orthogonal semigroups decay in physical time.  For a coarse-to-fine conclusion assume additionally Hypotheses~\ref{hyp:ch7-eliminated-sector-coercivity} and~\ref{hyp:ch7-YM-reverse-transfer-package}.  If the terminal bound is \(\mathsf g_K\geq\mathsf g_{\mathrm{IR}}>0\), the complete fine cutoff theory has a rank-one vacuum and a time-normalized one-step form gap \(\mathsf g_0\geq\rho_{\mathrm{rev}}>0\), where \(\mathsf g_k\) denotes the certified form constant in that package.  When the fine vacuum complement is nonzero, \(0<a_{\mathrm{cut},N}\mathsf g_0<1\), and its Hamiltonian gap is at least
\begin{equation}
 -\frac1{a_{\mathrm{cut},N}}\log(1-a_{\mathrm{cut},N}\mathsf g_0)\geq\mathsf g_0\geq\rho_{\mathrm{rev}}.
\end{equation}
\endgroup{}
\end{theorem}\begin{proof}
Apply the finite-horizon part of Theorem~\ref{thm:rg-closure} using the initial and terminal data of Hypothesis~\ref{hyp:ch7-YM-one-step}; its strict uniform contraction bound proves existence, uniqueness, and the stated radius estimate.  The hypothesis separately supplies the compatibility of these solutions.  The infinite-horizon branch follows from its infinite-horizon estimates under their stated hypotheses.  Exact pushforward identifies each iterate with the marginal of the preceding state relative to its pushed-forward reference measure.  Theorems~\ref{thm:large-fields} and~\ref{thm:gauge-identities}, with Corollary~\ref{cor:ch7-history-convergence}, supply the history and symmetry conclusions.  Theorem~\ref{thm:spectral-flow} transports an existing gap forward over the specified scales, and Corollary~\ref{cor:positive-flow-gap} gives the semigroup estimate.  For reverse transport, exact steps obey Proposition~\ref{prop:ch6-exact-spectral-splitting}, with Hypothesis~\ref{hyp:ch7-eliminated-sector-coercivity} retained for every nonzero complement. Controlled inexact comparisons use Theorem~\ref{thm:ch6-reverse-transfer}, with compression and cross-sector bounds supplied by Hypothesis~\ref{hyp:ch7-YM-reverse-transfer-package}.  Corollary~\ref{cor:ch6-reverse-iteration} and \eqref{eq:ch7-YM-reverse-residual} yield \(\mathsf g_0\geq\rho_{\mathrm{rev}}\) and vacuum uniqueness.  On a nonzero complement, injectivity of \(T_0\) gives \(0<a_{\mathrm{cut},N}\mathsf g_0<1\); inversion of \(E\mapsto a_{\mathrm{cut},N}^{-1}(1-e^{-a_{\mathrm{cut},N}E})\) gives the Hamiltonian estimate.  The one-directional comparison \eqref{eq:ch7-form-defect} is not used backward, and neither exactness nor the finite-horizon contraction proves the model-dependent local, spectral, or compatibility inputs.
\end{proof}\begin{corollary}[Gap preservation is distinct from gap generation]
\label{cor:ch7-preservation-not-generation}
The conclusions of \cref{thm:all-scale-rg} preserve a positive physical gap once such a gap has been proved at an input scale with a sufficient remaining defect budget.  In the reverse direction, the positive input is the certified terminal value \(\mathsf g_{\mathrm{IR}}\), and preservation additionally requires the strictly positive weighted residual \eqref{eq:ch7-YM-reverse-residual}.  For exact pullbacks that are onto at every step, put \(W=J_0\cdots J_{K-1}\). This is unitary from \(\mathcal H_K\) onto \(\mathcal H_0\), \(H_K=W^*H_0W\), and both defects and the reverse-transfer loss vanish. Exact pullbacks with a nonzero complement instead obey the minimum of the retained Hamiltonian gap and the complementary spectral lower edge in Proposition~\ref{prop:ch6-exact-spectral-splitting}; Hypothesis~\ref{hyp:ch7-eliminated-sector-coercivity} still controls each such complement. In either direction, a strictly positive lower bound from these estimates requires a strictly positive input at the starting scale of the comparison.  Establishing such coercivity along the tuned trajectory is a separate step.
\end{corollary}\begin{proof}
The only source of a positive lower bound in \cref{thm:spectral-flow} is the input value \(m_{k_0}\).  If \(m_{k_0}=0\), the lower bound in \eqref{eq:ch7-iterated-gap} is nonpositive.  Likewise, the reverse-transfer package cannot create a gap when \(\mathsf g_{\mathrm{IR}}=0\); its residual inequality only transports a separately established terminal gap.  For an onto exact chain, functional calculus for each vacuum-preserving unitary pullback gives the displayed equivalence at the physical spacing \(a_{k+1}=b_ka_k\), and iteration gives \(H_K=W^*H_0W\). Without surjectivity, Proposition~\ref{prop:ch6-exact-spectral-splitting} applies to the reducing range and its complement separately. No cyclicity assertion for \(SU(N)\) is used. Thus the spectral-flow theorem cannot create a gap from zero; the dynamical generation of a positive input value is the subject of Appendix~\ref{ch:uvir}.
\end{proof}\begin{remark}[Scope of the all-scale theorem]
\label{rem:ch7-scope}
The section proves the Banach-space iteration, backward tuning, multiscale history summation, gauge-covariance propagation, and summable spectral-defect mechanisms in complete abstract form.  Application to four-dimensional pure Yang-Mills requires verification of the model-specific Hypotheses~\ref{hyp:ch7-YM-one-step}, \ref{hyp:ch7-YM-large-field}, \ref{hyp:ch7-counterterm-completeness}, and~\ref{hyp:ch7-YM-spectral-flow}, together with Hypotheses~\ref{hyp:ch7-eliminated-sector-coercivity} and~\ref{hyp:ch7-YM-reverse-transfer-package} for any coarse-to-fine conclusion, and construction of the marginal sequence in Appendix~\ref{ch:uv}.  The ultraviolet-to-infrared theorem in Appendix~\ref{ch:uvir} must then produce the first cutoff-uniform physical coercivity estimate.  The forward form-comparison theorem controls the represented coarse sector.  A complete return from a coarse terminal gap to the fine theory uses the exact splitting of Proposition~\ref{prop:ch6-exact-spectral-splitting} for exact steps, retaining the separate estimate on each nonzero complement, and Theorem~\ref{thm:ch6-reverse-transfer} with Corollary~\ref{cor:ch6-reverse-iteration} for controlled inexact comparisons; the two directions are not interchangeable.  Spectral geometry enters the RG through positive mode decompositions, localizers, and physical form comparisons; it does not replace the nonperturbative estimates that establish those hypotheses.
\end{remark}

\section{The tuned Wilson trajectory and asymptotic freedom}
\label{ch:uv}
\bookmark[level=1,dest=appendix.I]{Appendix I. The tuned Wilson trajectory and asymptotic freedom}
\begingroup
\hypertarget{support.letter3}{}
\topic{guide.12}{Tuning the bare action at a fixed physical scale}
At a finite horizon the irrelevant data are prescribed by the bare
action at one end of the trajectory. The normalization of the physical
coupling and the relevant coordinates are prescribed at the other.
Prescribing all three data at either end would give a different
problem. We first solve the mixed equations in an effective-action
chart. We then ask whether the solution can be reached from the
specified family of bare actions. Throughout this argument the
direction of increasing $k$ is the direction of coarser lattices.

\sresult{lemma.9.27}{Lemma S9.27 (a fixed envelope for the marginal coupling).}
Under \sref{hypothesis.9.25}{S9.25} and \sref{hypothesis.9.26}{S9.26}, write
$\tau(u)=u+\beta_0u^3+\beta_1^{\rm cg}u^5$ and
$\tau_\pm(u)=\tau(u)\pm C_Ru^7$. For a sufficiently small upper threshold
$u_*$, both maps are increasing and $u<\tau_-(u)\leq\tau_+(u)$ for
$0<u\leq u_*$. Starting at $u_{N,N}^\pm=u_{\rm phys}$, set
\begin{equation}
 u_{k,N}^- =\tau_+^{-1}(u_{k+1,N}^-),\qquad
 u_{k,N}^+ =\tau_-^{-1}(u_{k+1,N}^+),\qquad
 \epsilon_{k,N}=(u_{k,N}^+)^p,\quad p>2 .
\end{equation}
Every controlled solution with the prescribed terminal coupling lies in
this interval at each $k$. Uniformly in $N$,
\begin{equation}
 S_4(N)=\sum_{k=0}^{N-1}(u_{k,N}^+)^4
 \leq u_{\rm phys}^4+u_{\rm phys}^2/\beta_0,\qquad
 u_{k,N}^+\leq\sqrt{3}\,u_{k,N}.
\end{equation}
The sum of the $p$th powers of the upper endpoints is uniformly bounded.
Given $\zeta>1$, the target threshold may be decreased so that
$1\leq\epsilon_{k+1,N}/\epsilon_{k,N}\leq\zeta$.

\emph{Proof.}
Each forward update lies between $\tau_-$ and $\tau_+$. Monotonicity
then proves the enclosure by backward induction, starting from the common
terminal value. For small $u$ the difference $u^{-2}-\tau_\pm(u)^{-2}$
is between $\beta_0$ and $3\beta_0$. The same bounds apply to the
actual update. It follows that $(u_{k,N}^+)^{-2}\geq
u_{\rm phys}^{-2}+\beta_0(N-k)$ and $u_{k,N}^{-2}\leq
u_{\rm phys}^{-2}+3\beta_0(N-k)$. Their ratio gives the factor
$\sqrt{3}$. Summing the first bound raised to the power $-p/2$ and
comparing with an integral gives
$u_{\rm phys}^p+2u_{\rm phys}^{p-2}/[\beta_0(p-2)]$.
Taking $p=4$ proves the estimate on $S_4(N)$. The weight-ratio claim
follows from $\tau_-(u)/u=1+O(u^2)$.\hfill$\square$

Fix a trial sequence $x_k=(r_k,K_k)$ with
$\|x\|_\epsilon=\max_k\epsilon_{k,N}^{-1}\|x_k\|\leq M$.
The marginal equation can now be solved backward at fixed $x$.
Indeed, $f_{k,N}(x_k,u)=\tau(u)+R^\beta_{k,N}(x_k;u)$ has
positive derivative on the prescribed intervals, and the endpoint
inequalities in the proof of S9.27 contain the required next value
in its image. Write $u(x)$ for this solution. To control how much it
changes as $x$ varies, put $Y=u^{-2}$ and
$\Psi_{k,N,\widetilde x_k}(Y)
=f_{k,N}(\widetilde x_k,Y^{-1/2})^{-2}$. The uniform differentiated
bounds are part of \sref{hypothesis.9.28}{S9.28}. The chain rule gives

\begin{equation*}
 \Psi'_{k,N,\widetilde x_k}(Y)=
 \left(\frac{u}{f_{k,N}(\widetilde x_k,u)}\right)^3
 \bigl[\tau'(u)+\partial_u R^\beta_{k,N}(\widetilde x_k;u)\bigr].
 \tag{\stagdest{equation.9.144}S9.144}\label{proof.folio:equation.9.144}
\end{equation*}
The first factor is $1-3\beta_0u^2+(6\beta_0^2-3\beta_1^{\rm cg})u^4
+O(u^6)$ and the second is $1+3\beta_0u^2+5\beta_1^{\rm cg}u^4
+O(u^6)$. The terms of order $u^2$ cancel. This matters because the
sum of the squared couplings grows with the horizon, whereas the sum of
the fourth powers stays bounded. Shrinking the target threshold gives

\begin{equation*}
 \left|\Psi'_{k,N,\widetilde x_k}(Y)-1\right|
   \leq C_1(u_{k,N}^+)^4,\qquad
 \left|(\Psi_{k,N,\widetilde x_k}^{-1})'(Y')-1\right|
   \leq 2C_1(u_{k,N}^+)^4 .
 \tag{\stagdest{equation.9.148}S9.148}\label{proof.folio:equation.9.148}
\end{equation*}
The second inequality is taken at $Y'$ in the image of the same interval.
Changing $x_k$ at fixed $u$ changes $f_{k,N}^{-2}$ by at most
$C_2 L_{\beta x}(u_{k,N}^+)^4\|x-\widetilde x\|_\epsilon$.
Here the first sector derivative of the remainder costs
$(u_{k,N}^+)^7/\epsilon_{k,N}$, differentiation of the inverse square
costs order $u^{-3}$, and the envelope controls their ratio. Applying
the lower derivative estimate to the two actual reciprocal arguments,
then iterating backwards from $Y_N=\widetilde Y_N$, bounds the accumulated
product by $\exp(C S_4(N))$. Finally
$|u-\widetilde u|=|Y-\widetilde Y|u^2\widetilde u^2/(u+\widetilde u)$.
Thus a uniform $C_m$ satisfies
\begin{equation}
 \max_k (u_{k,N}^+)^{-3}|u_{k,N}(x)-u_{k,N}(\widetilde x)|
 \leq C_m L_{\beta x}S_4(N)\|x-\widetilde x\|_\epsilon .
\end{equation}

\sresult{theorem.9.30}{Theorem S9.30 (the coupled finite-horizon problem).}
Assume \sref{hypothesis.9.25}{S9.25}, \sref{hypothesis.9.26}{S9.26} and
\sref{hypothesis.9.28}{S9.28}. With $C_G^{\rm env}
=(\lambda_*-\zeta)^{-1}+(1-q_*)^{-1}$, take the target threshold such
that, for one $\kappa_{\rm cpl}>0$,

\begin{equation*}
 Q_{\rm cpl}(u_{\rm phys},N)
 :=C_G^{\rm env}
 \bigl(\ell_*+L_{sg}C_m L_{\beta x}S_4(N)u_{\rm phys}^2\bigr)
 \leq1-\kappa_{\rm cpl}.
 \tag{\stagdest{equation.9.152}S9.152}\label{proof.folio:equation.9.152}
\end{equation*}
For each admissible $(K_{0,N},r_{\rm phys},u_{\rm phys})$ the mixed
problem has a unique controlled solution. The map
$(r_{0,N},u_{0,N})=\Phi_{\rm cpl,N}(K_{0,N},r_{\rm phys},u_{\rm phys},a)$
is $C^1$ in the stated normalized variables. At each fixed positive target assume joint $C^1$ extensions of the scalar steps and a uniform bound on $\sum_{k<N}\|D_z f_{k,N}\|/(u_{k,N}^+)^3$, with the sector and scalar arguments held fixed and $z$ the normalized parameter vector. Here $a$
is the parameter in the prescribed chart.

\emph{Proof.}
Set $\mathcal A(k,j+1)=A_{k,N}^{-1}\cdots A_{j,N}^{-1}$ and
$\mathcal B(k,j+1)=B_{k-1,N}\cdots B_{j+1,N}$, with the identity for
an empty product. Substitution of the backward marginal solution in the
finite Green equations gives
\begin{align*}
 (\mathcal T x)_{r,k}
 &=\mathcal A(k,N)r_{\rm phys}
   -\sum_{j=k}^{N-1}\mathcal A(k,j+1)F_{j,N}(x_j;u_j(x)),\\
 (\mathcal T x)_{K,k}
 &=\mathcal B(k,0)K_{0,N}
   +\sum_{j=0}^{k-1}\mathcal B(k,j+1)G_{j,N}(x_j;u_j(x)).
\end{align*}
After division by $\epsilon_{k,N}$ the backward source sum costs at
most $\sum_{h\geq0}\lambda_*^{-h-1}\zeta^h=(\lambda_*-\zeta)^{-1}$.
The increasing weights give $(1-q_*)^{-1}$ for the forward sum.
The boundary terms cost at most $\delta_0$. The radius inequality of
S9.28 places the image in the interior of the ball. For two inputs
the source difference includes both the direct Lipschitz term and the
variation of $u(x)$. Their sum in the weighted norm is at most
$(\ell_*+L_{sg} C_m L_{\beta x} S_4(N)u_{\rm phys}^2)
\|x-\widetilde x\|_\epsilon$. Equation (S9.152) now gives a contraction.
Its fixed point solves the recursions. Conversely, summing the
recursions from the prescribed ends recovers both Green equations.
This proves uniqueness in the controlled ball. In the normalized open
chart, $I-D_x\mathcal T$ has inverse norm at most
$\kappa_{\rm cpl}^{-1}$. The parameter-dependent fixed-point equation
bounds the derivative of the sector fixed point, including its restriction to the closed admissible cores. For the initial marginal component the chain rule also differentiates the backward scalar solution. The inverse products are uniformly bounded by the reciprocal derivative estimate (S9.144) and summability of fourth powers. The separate sum in the hypothesis controls the direct parameter contribution.
\hfill$\square$

\sresult{corollary.9.24}{Corollary S9.24 (the number of bare parameters).}
If $m$ independent relevant coordinates survive the exact gauge
identities, a bare family with fewer than $m$ independent parameters
cannot meet the relevant transversality condition. The derivative of
the mismatch maps its parameter space to the $m$-dimensional relevant
space and has rank at most the dimension of its source. Exact identities
can reduce $m$. Tuning the marginal coupling as well accounts for the
additional coordinate in \sref{hypothesis.9.31}{S9.31}.

\sresult{theorem.9.33}{Theorem S9.33 (the tuned ultraviolet trajectory).}
Under S9.25, S9.26, S9.28, S9.31 and \sref{hypothesis.9.32}{S9.32},
with (S9.152) and the scalar regularity and derivative condition of
\sref{theorem.9.30}{S9.30}, each admissible fixed terminal datum determines a unique
$C^1$ tuned bare family in the specified bounded parameter chart on all
finite horizons. With $a_{\rm cut,N}=L^{-N}a_{\rm phys}$,
\begin{equation}
 u_{0,N}^{-2}=2b_0(G)\log(a_{\rm phys}/a_{\rm cut,N})
       +O\bigl(\log\log(a_{\rm phys}/a_{\rm cut,N})\bigr),\qquad
 \|r_{k,N}\|+\|K_{k,N}\|\leq C u_{k,N}^p .
\end{equation}
The control constants are uniform in spatial volume and horizon. The
asymptotic constant may depend on the fixed terminal target. Agreement
of the effective data at common scales is exact or summably defective
as specified in S9.31.

\emph{Proof.}
For each bare irrelevant datum apply S9.30. The normalized mismatch
$H_N(b)$ of S9.31 vanishes exactly when the computed initial relevant
and marginal coordinates are those of the chosen bare action. The map
$b\mapsto b-L_N^{-1}H_N(b)$ is a contraction on the prescribed closed
ball and maps it into its interior. Convexity and the uniform derivative
bound give uniqueness on $P_0$. The mismatch derivative has inverse
norm at most $C_T/(1-\eta)$. The implicit-function theorem and uniqueness
therefore give the $C^1$ branch. Summing the inverse square of the
coupling update gives
\begin{equation}
 u_{0,N}^{-2}=u_{\rm phys}^{-2}+2\beta_0N+
 (2\beta_1^{\rm cg}-3\beta_0^2)\sum_{k<N}u_{k,N}^2
 +O\!\left(\sum_{k<N}u_{k,N}^4\right).
\end{equation}
S9.27 bounds the quadratic sum by
$u_{\rm phys}^2+\beta_0^{-1}\log(1+\beta_0 Nu_{\rm phys}^2)$,
and bounds the fourth-power sum uniformly. Substitution of
$\beta_0=b_0(G)\log L$ proves the first claim. The sector norm is
at most $M(u_{k,N}^+)^p\leq M3^{p/2}u_{k,N}^p$. Across horizons,
the exact identification or the summable discrepancy bound in S9.31
gives the claimed compatibility at fixed physical scale.\hfill$\square$

\hypertarget{proof.rev.topic.6.1}{}\sresult{theorem.9.21}{Theorem S9.21 (regularity of the auxiliary stable graph).}
A related abstract recursion uses decreasing weights
$\theta\epsilon_n\leq\epsilon_{n+1}\leq\epsilon_n$, expanding
coordinates with $\|A_n^{-1}\|\leq\lambda^{-1}<1$ and stable
coordinates with $\|B_n\|\leq q<\theta<1$.
On $\|r\|+\|k\|\leq M\epsilon_n$ let the summed norm of the
forcing at zero be at most $C_0\epsilon_n$ and its summed Lipschitz
constant at most $\ell$. Put $C_G=(\lambda-1)^{-1}+(\theta-q)^{-1}$.
If $\ell C_G<1$ and
$C_G(C_0+\ell M)+\delta/\epsilon_0\leq M$, each
$\|k_0\|\leq\delta$ gives a unique trajectory in the weighted ball.
Its initial expanding coordinate is a Lipschitz graph over $k_0$.
For joint $C^m$ regularity in $k_0$ and an external parameter it
suffices that the induced Lyapunov-Perron map be jointly $C^m$ on
an open neighborhood in the sequence space, initial data and external
parameter, with uniform strict contraction there.

\emph{Proof.}
In the norm $\sup_n(\|r_n\|+\|k_n\|)/\epsilon_n$ the backward
Green sum for the expanding variables costs $(\lambda-1)^{-1}$.
The forward stable sum costs $(\theta-q)^{-1}$. The initial inhomogeneous
term has norm at most $\|k_0\|/\epsilon_0$. These estimates give an
invariant ball and a contraction. Changing $k_0$ gives a trajectory
difference at most $\|k_0-\widetilde k_0\|/
[\epsilon_0(1-\ell C_G)]$. Evaluation at $n=0$ is bounded.
Under the joint smoothness assumption the implicit-function theorem
applies to $x-\mathcal T(x,k_0,p)=0$ since $I-D_x\mathcal T$ has a
Neumann inverse. For fixed Green operators a sufficient condition is
joint $C^m$ regularity of $\epsilon_n^{-1}(F_n,G_n)(\epsilon_n x,p)$,
with derivatives through order $m$ uniformly bounded and uniformly
continuous on the neighborhood across $n$. Lipschitz dependence alone
allows a corner in the graph. The finite Wilson problem above uses
the open normalized chart of S9.28.\hfill$\square$

\topic{guide.29}{The exact ultraviolet chart and the bare Wilson family}
\sresult{hypothesis.9.25}{Hypothesis S9.25 (the exact coordinate chart).}
Fix $L>1$, $a_{\rm phys}>0$, $a_{\rm cut,N}=L^{-N}a_{\rm phys}$
and $a_{k,N}=L^ka_{\rm cut,N}$ for $0\leq k\leq N$. Construct
coordinates $(r,u,K)\in\mathcal R\times[0,u_*]\times\mathcal K$
for the exact gauge-invariant coarse-graining transformation. Here
$\mathcal R$ contains the finite set of independent relevant local
gauge-invariant coordinates allowed by the exact symmetries, $u$ is
the marginal coupling in the continuum-action normalization, and
$\mathcal K$ is the irrelevant polymer space. Establish uniform chart
bounds for the prescribed conversion between $u$ and the
gauge-invariant observable coordinate. At each $k<N$ the actual updates
in this chart must be
\begin{align*}
 u_{k+1,N}&=u_{k,N}+\beta_0u_{k,N}^3+\beta_1^{\rm cg}u_{k,N}^5+
 R^\beta_{k,N}(x_{k,N};u_{k,N}),\\
 r_{k+1,N}&= A_{k,N}r_{k,N}+ F_{k,N}(x_{k,N};u_{k,N}),\\
 K_{k+1,N}&= B_{k,N}K_{k,N}+ G_{k,N}(x_{k,N};u_{k,N}),
 \qquad x_{k,N}=(r_{k,N},K_{k,N}).
\end{align*}
Require gauge invariance and $C^3$ coordinate maps and components on
open neighborhoods of the controlled sets, uniformly in finite volume
and horizon. The linear operators are independent of the marginal
path on the envelope. Its residual influence enters $F$ and $G$.
The bare Wilson action and the required counterterms fix $K_{0,N}$.
The other two boundary conditions are $u_{N,N}=u_{\rm phys}$ and
$r_{N,N}=r_{\rm phys}$. Only the relevant linear block is inverted.

\sresult{hypothesis.9.26}{Hypothesis S9.26 (the exact marginal remainder).}
In the preceding scalar coordinate the leading coefficient must be
$\beta_0=b_0(G)\log L$, $b_0(G)=11C_2(G)/[3(4\pi)^2]>0$,
and $|R^\beta_{k,N}(x;u)|\leq C_Ru^7$ throughout the controlled
sector domain, uniformly in $k$, horizon, cutoff and spatial volume.
In particular the remainder includes the contribution of the large-field
part, localization and coordinate extraction. For an ultraviolet scalar
step $\sigma(u)=u-\beta_0u^3+\beta_1^{\rm uv}u^5+O(u^7)$,
coefficient matching in its scalar inverse gives
$\beta_1^{\rm cg}=3\beta_0^2-\beta_1^{\rm uv}$. Recovering
this recursion from the interacting Wilson map requires control of both
the marginal coordinate and the sector-dependent error.

\sresult{hypothesis.9.28}{Hypothesis S9.28 (uniform estimates on the mixed problem).}
Choose $J=(0,\bar u)$, $0<\bar u\leq u_*$, and a parameter interval
$I$. For every target $u_{\rm phys}\in J$ and admissible $a\in I$,
use the fixed envelopes of \sref{lemma.9.27}{S9.27}. All the following
bounds must be uniform from $k=0$, in finite volume, horizon and these
parameters. Require
\begin{equation}
 1\leq\epsilon_{k+1,N}/\epsilon_{k,N}\leq\zeta<\lambda_*,
 \qquad \|A_{k,N}^{-1}\|\leq\lambda_*^{-1}<1, \qquad
 \|B_{k,N}\|\leq q_*<1,
\end{equation}
with $1<\zeta$ and $0<q_*$. At a fixed $k,N$ abbreviate the upper
envelope by $u^+$ and the weight by $\epsilon$.
For $\|x\|,\|\widetilde x\|\leq M\epsilon$ with
$\|x\|=\|r\|+\|K\|$ and both couplings in the envelope, the
required inequalities are
\begin{align*}
 \|F(0;u)\|+\|G(0;u)\|&\leq C_0\epsilon,\\
 \|F(x;u)-F(\widetilde x;\widetilde u)\|
 +\|G(x;u)-G(\widetilde x;\widetilde u)\|
 &\leq \ell_*\|x-\widetilde x\|
 +L_{sg}\frac{\epsilon}{u^+}|u-\widetilde u|,\\
 |R^\beta(x;u)-R^\beta(\widetilde x;\widetilde u)|
 &\leq L_{\beta x}\frac{(u^+)^7}{\epsilon}\|x-\widetilde x\|
 +L_{\beta g}(u^+)^6|u-\widetilde u| .
\end{align*}
All constants on the right are nonnegative. The local derivative bounds
are $\|D_x R^\beta\|\leq L_{\beta x}(u^+)^7/\epsilon$ and
$|\partial_u R^\beta|\leq L_{\beta g}(u^+)^6$. Choose $\bar u$ so
that the scalar update at fixed $x$ has positive derivative on its
envelope interval. The normalized data satisfy
$\|K_{0,N}\|/\epsilon_{0,N}+\|r_{\rm phys}\|/\epsilon_{N,N}
\leq\delta_0$. With positive fixed margins $\kappa_0,\kappa_B$,
require
\begin{equation}
 \ell_* C_G^{\rm env}\leq1-\kappa_0,\qquad
 C_G^{\rm env}(C_0+\ell_* M)+\delta_0\leq M-\kappa_B .
\end{equation}
The target interval used in \sref{theorem.9.30}{S9.30} must also
satisfy \sref{equation.9.152}{(S9.152)} uniformly in $N$.

The differentiability needed here concerns the whole normalized
Green map. On $X_N=\ell^\infty(\{0,\ldots,N\};\mathcal R\times\mathcal K)$
write $(D_{N,u_{\rm phys}}y)_k=\epsilon_{k,N}y_k$. Use
$\widehat K_0=K_{0,N}/\epsilon_{0,N}$ and
$\widehat r_N=r_{\rm phys}/\epsilon_{N,N}$ for the normalized
boundary data. Conjugate the coupled Green map of S9.30 by
$D_{N,u_{\rm phys}}$ and substitute these boundary data after restoring
their weights. Require the resulting map, as a function of
$(y,\widehat K_0,\widehat r_N,u_{\rm phys},a)$, to extend jointly
$C^1$ to the open product of the radius-$M+\delta_M$ state ball, the
radius-$\delta_0+\delta_K$ boundary ball in the sum norm, $J$ and
an open neighborhood $I^\circ\supset I$, for fixed
$\delta_M,\delta_K>0$. The extension must agree on the original
closed cores, and the normalized differentiated estimates there must
hold uniformly, including derivatives of the envelope and its diagonal
identifications. Ordinary smoothness of a chart at each fixed scale
alone gives no such uniform bound.

\sresult{hypothesis.9.31}{Hypothesis S9.31 (bare transversality and compatibility of horizons).}
Put $m=\dim\mathcal R$. The Wilson actions augmented only by
counterterms required by exact coordinate extraction must admit
normalized parameters $b\in P$, open in $\mathbb R^{m+1}$, and
$C^1$ bare coordinate maps
$(\rho_N,\nu_N,\kappa_N):P\times J\times I^\circ\to
\mathcal R\times(0,u_*]\times\mathcal K$. At each fixed target
form the normalized mismatch
\begin{equation}
 H_N(b)=
 \operatorname{diag}\bigl(\epsilon_{0,N}^{-1}I_{\mathcal R},
 (u_{0,N}^+)^{-3}\bigr)
 \bigl[(\rho_N(b),\nu_N(b))
 -\Phi_{\rm cpl,N}(\kappa_N(b),r_{\rm phys},u_{\rm phys},a)\bigr].
\end{equation}
There must be a bounded convex open $P_0\Subset P$, a reference point
$b_N^\circ$, a fixed radius $d>0$ with
$\overline B_d(b_N^\circ)\subset P_0$, and an invertible
$L_N:\mathbb R^{m+1}\to\mathcal R\times\mathbb R$ such that
\begin{equation}
 \|L_N^{-1}\|\leq C_T,\qquad
 \sup_{b\in P_0}\|I-L_N^{-1}D_bH_N(b)\|\leq\eta<1,\qquad
 \|L_N^{-1}H_N(b_N^\circ)\|<(1-\eta)d .
\end{equation}
The constants and the strict residual margin are uniform in volume,
horizon and parameters. Each bare irrelevant datum on $P_0$ must be
admissible. The prescribed relevant normalization is that of pure
Yang-Mills theory, with zero terminal coordinates for excluded
physical deformations. The plaquette action itself has one variable
coupling. For its use here, identify the solutions of this mismatch
within that family, taking account of redundancies proved by exact
identities.

There is a further condition across horizons. Either adding one finer
step gives identical effective interactions, selected states,
normalization of observables and physical-time transfer data at every
common scale, or, for each fixed target, there are $d_N\geq0$ with
$\sum_Nd_N<\infty$, the sequence and bound uniform in volume. In
the second case require, after the prescribed identifications,
\begin{equation}
 \max_{0\leq k\leq N}
  \frac{\|x_{k+1,N+1}-x_{k,N}\|}{\epsilon_{k,N}}+
 \max_{0\leq k\leq N}
  \frac{|u_{k+1,N+1}-u_{k,N}|}{(u_{k,N}^+)^3}\leq d_N .
\end{equation}
At each fixed coarse scale, bounded state correlations, renormalized
local-distribution pairings on their stated test domains, form data
and physical-time semigroup matrix elements on the common comparison
core must obey the corresponding $C_{\rm test}d_N$ difference estimates,
uniform on compact physical-time intervals. Use the same state, field,
domain and vacuum identifications as in the continuum construction.
Summing this estimate makes the specified data Cauchy. Construction
of the local distributions and the comparison of physical Hilbert
spaces still require their own hypotheses.

\sresult{hypothesis.9.32}{Hypothesis S9.32 (gauge identities and counterterm completeness).}
Establish preservation by the exact renormalization map of the
gauge identities defining the physical coordinate space, with constants
uniform along the ultraviolet trajectory. Its coordinates must include
every local relevant or marginal gauge-invariant counterterm allowed by
the exact lattice symmetries. Every excluded coordinate must be ruled
out by a proved identity. This completeness is needed to interpret the
finite-dimensional mismatch as tuning all relevant physical directions.

\topic{proof.detail.lattice.ultraviolet}{Uniform estimates for the finite-horizon Green map}
At a fixed terminal length $a_{\rm phys}$, let $N$ be the number of blocking steps and $k=0,\ldots,N$ the scale index. The bare action prescribes the initial irrelevant coordinate $K_{0,N}$, while $r_{\rm phys}$ and $u_{\rm phys}$ prescribe the terminal relevant coordinate and coupling.

Let $u^-_{k,N}$ and $u^+_{k,N}$ be the
lower and upper scalar envelopes obtained by reversing the extreme
one-step maps of Lemma~\sref{lemma.9.27}{S9.27} from their common terminal
value $u_{\rm phys}$. The upper envelope is obtained by inverting the
smaller forward update. Monotonicity then compares every admissible
solution to these fixed envelopes, independently of the sector sequence
used in that solution. Fix $p>2$ as in Hypothesis~\sref{hypothesis.9.28}{S9.28} and use the
weights $\epsilon_{k,N}=(u^+_{k,N})^p$. The envelope obeys
\begin{equation*}
 S_4(N):=\sum_{k=0}^{N-1}(u^+_{k,N})^4
 \leq u_{\rm phys}^4+\frac{u_{\rm phys}^2}{\beta_0},
 \qquad u^+_{k,N}\leq\sqrt{3}\,u_{k,N}.
 \tag{S9.a}\label{eq:supp:green-envelope}
\end{equation*}
Indeed, after the target is restricted to the stated small-coupling
range, each backward step increases the reciprocal squared coupling by
an amount between $\beta_0$ and $3\beta_0$. Summing the increments and
comparing the decreasing square-reciprocal bound with its integral
gives \eqref{eq:supp:green-envelope}.

Fix $x=(r,K)$ and solve for its marginal path with the prescribed terminal value. In reciprocal-square coordinates the derivative of a single marginal step is $1+O(u^4)$, since the terms of order $u^2$ cancel (Eqs.~(\sref{equation.9.144}{S9.144})-(\sref{equation.9.148}{S9.148})). Equation~\eqref{eq:supp:green-envelope} bounds the product of these derivatives independently of the horizon. Converting a difference of reciprocal squares back to a coupling difference costs at most $(u^+_{k,N})^3$ times that difference, giving the marginal response in the sector norm.

Write $A_{k,N}$ for the linear evolution of the relevant coordinates
and $B_{k,N}$ for that of the irrelevant coordinates. Write
$F_{k,N}$ and $G_{k,N}$ for the corresponding nonlinear terms.
Use $\mathcal A(k,j+1)=A_{k,N}^{-1}\cdots A_{j,N}^{-1}$ and
$\mathcal B(k,j+1)=B_{k-1,N}\cdots B_{j+1,N}$, with empty products
equal to the identity. For the fixed terminal marginal solution
$u=u(x)$, the finite Green map $\mathcal T_{\rm cpl,N}$ reads
\begin{equation*}
\begin{aligned}
 (\mathcal T_{\rm cpl,N}x)_{r,k}
 &=\mathcal A(k,N)r_{\rm phys}
     -\sum_{j=k}^{N-1}\mathcal A(k,j+1)F_{j,N}(x_j;u_{j,N}),\\
 (\mathcal T_{\rm cpl,N}x)_{K,k}
 &=\mathcal B(k,0)K_{0,N}
     +\sum_{j=0}^{k-1}\mathcal B(k,j+1)G_{j,N}(x_j;u_{j,N}).
\end{aligned}
\tag{S9.b}\label{eq:supp:green-map}
\end{equation*}
For the relevant variable the source sum runs from the current scale
to the terminal scale. For the irrelevant variable only previous scales
contribute. The weight ratio is at most $\zeta$, smaller than the
relevant expansion factor $\lambda_*>1$; each inverse relevant
propagator has norm at most $\lambda_*^{-1}$. The stable propagator
has norm at most $q_*<1$. Geometric summation therefore costs at most
$(\lambda_*-\zeta)^{-1}$ in the backward source sum and
$(1-q_*)^{-1}$ in the forward source sum. Both estimates are uniform
in the horizon.

Under Hypothesis~\sref{hypothesis.9.28}{S9.28}, the Green map sends the weighted ball strictly into itself. In the norm $\|x\|_\epsilon=\sup_k\|x_k\|/\epsilon_{k,N}$, inequality~(\sref{equation.9.152}{S9.152}) bounds the Lipschitz constant of the Green map, including its marginal response, by $1-\kappa_{\rm cpl}$ for a fixed $\kappa_{\rm cpl}>0$. Its unique fixed point and the associated marginal path solve the coupled equations. Joint $C^1$ control in the state and bare data on an open neighborhood gives a uniform bound $\kappa_{\rm cpl}^{-1}$ for the inverse of the linearization of the fixed-point equation. In the auxiliary stable-graph theorem (\sref{theorem.9.21}{S9.21}), Lipschitz dependence on the initial datum follows from uniform contraction and Lipschitz dependence of the map on that datum. Joint $C^m$ regularity of the graph requires corresponding regularity of the map.
\endgroup
\Dtopic{full.9}{Finite-horizon solutions of the ultraviolet recursion}
The ultraviolet problem is logically distinct from the infrared mass-gap problem.  A finite-cutoff theory may possess a transfer-matrix gap in a strong-coupling domain while failing to approach a nontrivial continuum theory, and a perturbatively asymptotically free beta function may coexist with a complete absence of nonperturbative control at large distances.  A rigorous construction must therefore identify a gauge-invariant running coupling, prove that this coupling is a legitimate coordinate of the exact renormalization map, construct a tuned trajectory that remains in the ultraviolet control domain through a number of steps diverging with the cutoff, and verify that the short-distance observable algebra has the normalization and gauge identities of pure Yang-Mills theory.  The perturbative discovery of asymptotic freedom supplies the expected leading coefficient of the beta function \cite{r3,r4}; the constructive problem is to obtain that coefficient, together with a uniform remainder and the required stable trajectory, from an exact nonperturbative renormalization map.  The small-field renormalization programme of Ba\l aban provides the closest rigorous framework presently available for four-dimensional lattice gauge fields \cite{r15,r27,r16}.  Finite-volume couplings defined through the Schr\"odinger functional or the Yang-Mills gradient flow provide useful gauge-invariant coordinates and step-scaling schemes \cite{LuscherWeiszWolff1991,LuscherNarayananWeiszWolff1992,Luscher2010,LuscherWeisz2011}.

The section separates the functional-analytic content from the model-dependent gauge-theory estimates.  Analyticity of finite-volume couplings, covariance of the Wilson flow, scheme independence of the first two coefficients of a discrete beta function, asymptotics of a controlled marginal recursion, construction of the relevant-coordinate stable graph, and transversality-based tuning are proved in complete detail.  The genuinely Yang-Mills-specific statements are then formulated as explicit hypotheses with full uniformity requirements.  Under those hypotheses, the section proves the existence of an asymptotically free tuned ultraviolet trajectory and derives its quantitative scaling laws.  No conclusion concerning infrared mass generation is drawn here; that problem is addressed only after the ultraviolet trajectory has been constructed.

Let \(G\) be a compact connected Lie group with Lie algebra \(\mathfrak g\), endowed with an \(\operatorname{Ad}G\)-invariant inner product.  Let \(\Lambda=(V,E)\) be a finite connected oriented graph representing a finite spatial or Euclidean lattice region.  One orientation of each unoriented edge is fixed once and for all.  The finite-dimensional configuration manifold and gauge group are
\begin{equation}
 \mathcal A_\Lambda=G^E,
 \qquad
 \mathcal G_\Lambda=G^V.
 \label{eq:ch8-config-gauge}
\end{equation}
The gauge action is
\begin{equation}
 (h\cdot U)_{xy}=h_xU_{xy}h_y^{-1},
 \qquad h\in\mathcal G_\Lambda,
 \quad U\in\mathcal A_\Lambda.
 \label{eq:ch8-gauge-action}
\end{equation}
The product of normalized Haar measures is denoted by \(\dd U\).  Since \(\mathcal A_\Lambda\) is compact, every continuous function on it is bounded and integrable.

\Dtopic{technical.25}{A coupling defined by Wilson flow}
\begin{definition}[Finite-volume interaction and expectation]
\label{def:ch8-finite-volume-interaction}
A finite-volume interaction is a real-valued continuous gauge-invariant function
\begin{equation}
 V:\mathcal A_\Lambda\longrightarrow\mathbb R.
 \label{eq:ch8-interaction}
\end{equation}
Its partition function and normalized expectation are
\begin{equation}
 Z(V)=\int_{\mathcal A_\Lambda}e^{-V(U)}\,\dd U,
 \qquad
 \langle F\rangle_V
 =\frac{1}{Z(V)}\int_{\mathcal A_\Lambda}F(U)e^{-V(U)}\,\dd U.
 \label{eq:ch8-expectation}
\end{equation}
If \(F\) is gauge invariant, then \(\langle F\rangle_V\) depends only on the induced probability measure on the orbit space.
\end{definition}

The following elementary analytic statement is used repeatedly.  Its compactness hypothesis is exactly what makes the finite-volume construction harmless; no corresponding infinite-volume conclusion is implicit.

\begin{lemma}[Holomorphic dependence of compact normalized integrals]
\label{lem:ch8-holomorphic-expectation}
Let \(\mathcal B\) be a complex Banach space, let \(\mathcal U\subset\mathcal B\) be open, and let
\begin{equation}
 W:\mathcal U\longrightarrow C(\mathcal A_\Lambda;\mathbb C)
 \label{eq:ch8-W-map}
\end{equation}
be Fr\'echet holomorphic with respect to the uniform norm.  Fix \(F\in C(\mathcal A_\Lambda;\mathbb C)\), and suppose that \(W(b)\) is real-valued for real parameters in a real form of \(\mathcal B\).  Define
\begin{equation}
 Z(b)=\int e^{-W(b)(U)}\,\dd U,
 \qquad
 N_F(b)=\int F(U)e^{-W(b)(U)}\,\dd U.
 \label{eq:ch8-Z-N}
\end{equation}
Then \(Z\) and \(N_F\) are holomorphic on \(\mathcal U\).  At every point \(b\in\mathcal U\) for which \(Z(b)\ne0\), the quotient \(N_F(b)/Z(b)\) is holomorphic in a neighborhood of \(b\).
\end{lemma}

\begin{proof}
Fix \(b_0\in\mathcal U\).  Choose \(r>0\) so that the closed ball \(\overline B(b_0,r)\) is contained in \(\mathcal U\).  Holomorphy of \(W\) implies local boundedness, hence there is \(M<\infty\) with
\begin{equation}
 \sup_{b\in\overline B(b_0,r)}\|W(b)\|_\infty\le M.
 \label{eq:ch8-W-bound}
\end{equation}
The exponential map on the Banach algebra \(C(\mathcal A_\Lambda)\) is entire, and therefore \(b\mapsto e^{-W(b)}\) is holomorphic as a map into that Banach algebra.  To verify holomorphy of the integral directly, let \(v\in\mathcal B\) and choose \(\rho>0\) such that \(b_0+zv\in\mathcal U\) whenever \(|z|<\rho\).  The scalar function
\begin{equation}
 z\longmapsto e^{-W(b_0+zv)(U)}
 \label{eq:ch8-line-holomorphic}
\end{equation}
 is holomorphic for every \(U\), while \eqref{eq:ch8-W-bound} gives the uniform bound \(e^M\) on a smaller disk.  Morera's theorem and Fubini's theorem show that the integral around every triangle in that disk vanishes.  Thus \(Z\) is G\^ateaux holomorphic and locally bounded, hence Fr\'echet holomorphic.  The same argument, with the integrable uniform majorant \(\|F\|_\infty e^M\), applies to \(N_F\).  Finally, the reciprocal of a nonvanishing holomorphic scalar function is holomorphic, which proves the assertion about the normalized expectation.
\end{proof}

\begin{proposition}[Derivative and connected-correlation formulas]
\label{prop:ch8-derivative-cumulants}
Let \(s\mapsto V_s\in C(\mathcal A_\Lambda;\mathbb R)\) be \(C^m\) in the uniform norm on an interval, and let \(F\in C(\mathcal A_\Lambda)\).  Then \(s\mapsto\langle F\rangle_{V_s}\) is \(C^m\).  If \(\dot V_s\) denotes the derivative, then
\begin{equation}
 \frac{\dd}{\dd s}\langle F\rangle_{V_s}
 =-\langle F;\dot V_s\rangle_{V_s},
 \label{eq:ch8-first-derivative}
\end{equation}
where
\begin{equation}
 \langle F;G\rangle_V
 =\langle FG\rangle_V-\langle F\rangle_V\langle G\rangle_V.
 \label{eq:ch8-connected-two}
\end{equation}
If \(V_s=V_0+sG\), then for every \(n\le m\),
\begin{equation}
 \frac{\dd^n}{\dd s^n}\bigg|_{s=0}\langle F\rangle_{V_0+sG}
 =(-1)^n\langle F;\underbrace{G;\ldots;G}_{n\text{ copies}}\rangle_{V_0},
 \label{eq:ch8-higher-cumulant}
\end{equation}
with the right-hand side equal to the joint cumulant obtained by differentiating
\begin{equation}
 \log\left\langle e^{t_0F+t_1G_1+\cdots+t_nG_n}\right\rangle_V
 \label{eq:ch8-cumulant-generator}
\end{equation}
 at the origin.
\end{proposition}

\begin{proof}
Compactness and uniform differentiability allow differentiation under the integral sign.  Writing \(N_s=\int Fe^{-V_s}\dd U\) and \(Z_s=\int e^{-V_s}\dd U\), one obtains
\begin{equation}
 \dot N_s=-Z_s\langle F\dot V_s\rangle_{V_s},
 \qquad
 \dot Z_s=-Z_s\langle\dot V_s\rangle_{V_s}.
 \label{eq:ch8-NZ-derivatives}
\end{equation}
The quotient rule gives \eqref{eq:ch8-first-derivative}.  Repeated differentiation in the affine case \(V_s=V_0+sG\) gives the cumulant formula.  Equivalently, introduce the two-parameter generating function
\begin{equation}
 \Phi(t,s)=\log\int e^{tF-sG-V_0}\,\dd U.
 \label{eq:ch8-Phi}
\end{equation}
The mixed derivative \(\partial_t\partial_s^n\Phi(0,0)\) equals \((-1)^n\) times the joint cumulant in \eqref{eq:ch8-higher-cumulant}; the same derivative is obtained by differentiating the normalized expectation.  All derivatives are justified by uniform boundedness on the compact configuration space.
\end{proof}

A particularly useful class of gauge-invariant coupling coordinates is obtained by smoothing the gauge field before measuring a local energy.  In finite volume this construction is an ordinary differential equation on a compact manifold.

\begin{definition}[Finite-lattice Wilson flow]
\label{def:ch8-wilson-flow}
Equip \(\mathcal A_\Lambda=G^E\) with the product bi-invariant Riemannian metric.  Let \(S:\mathcal A_\Lambda\to\mathbb R\) be a smooth gauge-invariant action.  The Wilson flow generated by \(S\) is the flow \(\Phi_t\) of the vector field \(-\nabla S\):
\begin{equation}
 \frac{\dd}{\dd t}\Phi_t(U)
 =-\nabla S\bigl(\Phi_t(U)\bigr),
 \qquad
 \Phi_0(U)=U.
 \label{eq:ch8-wilson-flow}
\end{equation}
\end{definition}

\begin{proposition}[Global existence, covariance, and dissipation]
\label{prop:ch8-flow-properties}
The flow \(\Phi_t\) in Definition~\ref{def:ch8-wilson-flow} exists uniquely for every \(t\in\mathbb R\), is smooth in \((t,U)\), and satisfies
\begin{equation}
 \Phi_t(h\cdot U)=h\cdot\Phi_t(U)
 \label{eq:ch8-flow-covariance}
\end{equation}
for every \(h\in\mathcal G_\Lambda\).  Along every trajectory,
\begin{equation}
 \frac{\dd}{\dd t}S\bigl(\Phi_t(U)\bigr)
 =-\left\|\nabla S\bigl(\Phi_t(U)\bigr)\right\|^2\le0.
 \label{eq:ch8-flow-dissipation}
\end{equation}
If \(S\) is real analytic, then \(\Phi_t(U)\) is real analytic jointly in \((t,U)\) on every bounded time interval.
\end{proposition}

\begin{proof}
The vector field \(-\nabla S\) is smooth on the compact manifold \(\mathcal A_\Lambda\), hence it is complete.  Standard uniqueness for ordinary differential equations gives a global smooth flow.  Gauge invariance of \(S\), together with the fact that the gauge action is isometric, implies
\begin{equation}
 \nabla S(h\cdot U)=h_*\nabla S(U).
 \label{eq:ch8-gradient-equivariance}
\end{equation}
Thus both sides of \eqref{eq:ch8-flow-covariance} solve the same initial-value problem, and uniqueness proves covariance.  The chain rule gives \eqref{eq:ch8-flow-dissipation}.  Real-analytic dependence of solutions on time, initial conditions, and analytic vector fields is a finite-dimensional ordinary differential equation theorem; it may also be obtained locally by Picard iteration in analytic coordinates and then extended along the global trajectory by uniqueness.
\end{proof}

The continuum Yang-Mills gradient flow and its perturbative renormalization properties were developed in \cite{Luscher2010,LuscherWeisz2011}.  The finite-lattice construction above requires only compact finite-dimensional analysis and does not presuppose the continuum theory.

\begin{definition}[Flowed observable coupling]
\label{def:ch8-flow-coupling}
Let \(\mathcal E\in C^\omega(\mathcal A_\Lambda;\mathbb R)\) be gauge invariant, and let \(t>0\).  Put
\begin{equation}
 \mathcal E_t(U)=\mathcal E\bigl(\Phi_t(U)\bigr).
 \label{eq:ch8-flowed-energy}
\end{equation}
For a positive normalization constant \(\kappa\), define the squared flowed coupling associated with an interaction \(V\) by
\begin{equation}
 u_{t,\kappa}(V)=\kappa\,t^2\langle\mathcal E_t\rangle_V.
 \label{eq:ch8-flow-coupling}
\end{equation}
The normalization is chosen in applications so that the weak-coupling expansion begins with the squared marginal gauge coupling.
\end{definition}

\begin{lemma}[Gauge invariance and regularity of the flowed coupling]
\label{lem:ch8-flow-coupling-regularity}
The observable \(\mathcal E_t\) is gauge invariant.  If \(b\mapsto V(b)\) is a holomorphic family of interactions in the sense of Lemma~\ref{lem:ch8-holomorphic-expectation}, then \(b\mapsto u_{t,\kappa}(V(b))\) is holomorphic wherever the partition function does not vanish.  On the real gauge-invariant subspace it is real analytic.
\end{lemma}

\begin{proof}
Gauge covariance of the flow and gauge invariance of \(\mathcal E\) imply
\begin{equation}
 \mathcal E_t(h\cdot U)
 =\mathcal E\bigl(h\cdot\Phi_t(U)\bigr)
 =\mathcal E_t(U).
 \label{eq:ch8-flowed-gauge-invariance}
\end{equation}
The regularity assertion follows from Lemma~\ref{lem:ch8-holomorphic-expectation}, because \(\mathcal E_t\) is continuous and bounded on the compact configuration space.
\end{proof}

The flowed coupling is one possible choice.  A Schr\"odinger-functional response or a finite-size Wilson-loop observable can be used instead; the abstract statements below require only gauge invariance, analyticity, and a nondegenerate derivative.  The following theorem gives the exact local-coordinate criterion.

\begin{theorem}[Gauge-invariant renormalized coupling as a local coordinate]
\label{thm:ren-coupling}
Let \(\mathcal X\) be a complex Banach space of finite-volume gauge-invariant interactions continuously embedded in \(C(\mathcal A_\Lambda;\mathbb C)\).  Let \(V_*\in\mathcal X\) be real, and let
\begin{equation}
 V(c,K)=V_*+c\mathcal O_*+K
 \label{eq:ch8-coordinate-splitting}
\end{equation}
with \(c\in\mathbb C\), \(K\in\mathcal X_0\), where \(\mathcal X=\mathbb C\mathcal O_*\oplus\mathcal X_0\) topologically.  Let \(u(V)\) be a gauge-invariant observable coupling of the form
\begin{equation}
 u(V)=\langle\mathcal Q\rangle_V
 \label{eq:ch8-observable-coupling}
\end{equation}
for a bounded gauge-invariant observable \(\mathcal Q\).  Suppose
\begin{equation}
 \partial_c u\bigl(V(c,K)\bigr)\big|_{(c,K)=(0,0)}
\neq 0.
 \label{eq:ch8-nondegenerate-coupling}
\end{equation}
Then there are neighborhoods \(\mathcal U\) of \(V_*\), \(\mathcal V\) of \((u_*,0)\) in \(\mathbb C\times\mathcal X_0\), with \(u_*=u(V_*)\), and a unique holomorphic function
\begin{equation}
 c=c(u,K)
 \label{eq:ch8-c-as-function}
\end{equation}
with \(V(c(u,K),K)\in\mathcal U\) throughout \(\mathcal V\) for which
\begin{equation}
 u\bigl(V(c(u,K),K)\bigr)=u.
 \label{eq:ch8-coordinate-inverse}
\end{equation}
Thus \((u,K)\) is a local holomorphic coordinate system on \(\mathcal U\).  For the real-coordinate conclusion assume additionally that
\(\mathcal Q\) and \(\mathcal O_*\) are real-valued and that projection onto
\(\mathcal X_0\) along \(\mathbb C\mathcal O_*\) takes real interactions to
real interactions. Then the chart and its inverse restrict to mutually inverse
real-analytic maps between the corresponding real parts of
\(\mathcal U\) and \(\mathcal V\), with \(c(u,K)\) real for real data.
\end{theorem}

\begin{proof}
By Lemma~\ref{lem:ch8-holomorphic-expectation}, the map
\begin{equation}
 \mathcal F(c,u,K)=u\bigl(V(c,K)\bigr)-u
 \label{eq:ch8-implicit-map}
\end{equation}
 is holomorphic near \((0,u_*,0)\).  It satisfies \(\mathcal F(0,u_*,0)=0\), and its derivative in the scalar variable \(c\) is nonzero by \eqref{eq:ch8-nondegenerate-coupling}.  The holomorphic implicit-function theorem on Banach spaces therefore gives a unique holomorphic solution \(c(u,K)\) near \((u_*,0)\).  The inverse coordinate map is \((u,K)\mapsto V(c(u,K),K)\). Shrink
\(\mathcal V\) so that \(V(\overline{c(u,K)},K)\) lies in the original
uniqueness neighborhood, and shrink \(\mathcal U\) by the inverse image of
this new chart neighborhood. Under the additional reality assumptions, the
normalized integral and the complementary projection are real on real
interactions. For real \((u,K)\), conjugating the integral gives the same
equation for \(\overline{c(u,K)}\), so local uniqueness gives
\(\overline{c(u,K)}=c(u,K)\). Restriction of the analytic maps to these
real subspaces now gives the claim.
\end{proof}

\begin{remark}
The nondegeneracy condition \eqref{eq:ch8-nondegenerate-coupling} is a genuine mathematical requirement.  Gauge invariance and analyticity alone do not imply that an observable detects the marginal gauge coordinate.  In a constructive application the derivative must be computed and bounded away from zero uniformly in the finite-volume and cutoff parameters used to define the scheme.
\end{remark} 
A finite-volume running coupling is useful only after its response to a change of scale has been controlled.  Fix a blocking factor \(L>1\).  The scalar recursion below is indexed toward the ultraviolet, decreasing the spacing by \(L^{-1}\).  It is an abstract one-dimensional recursion; the Yang-Mills construction later in this section instead runs the exact coarse-graining map from a cutoff to a fixed physical scale on a finite horizon.

\Dtopic{technical.26}{Step scaling and ultraviolet decay}
\begin{definition}[Coupling scheme and step-scaling map]
\label{def:ch8-step-scaling}
Let \(\Gamma\) be a local one-dimensional manifold of effective interactions and let \(\mathcal R:\Gamma\to\Gamma\) be a real-analytic scalar ultraviolet step.  Such a step may be the inverse of a locally invertible scalar coarse-graining coordinate; no inverse of the full renormalization transformation is asserted.  A coupling scheme is a real-analytic function
\begin{equation}
 g:\Gamma\longrightarrow[0,\infty)
 \label{eq:ch8-coupling-scheme}
\end{equation}
that is a local coordinate on \(\Gamma\).  The scalar step-scaling map \(\sigma\) is defined by
\begin{equation}
 \sigma(g(V))=g(\mathcal R V),
 \qquad V\in\Gamma.
 \label{eq:ch8-step-scaling}
\end{equation}
\end{definition}

\begin{lemma}[Conjugacy under a change of coupling scheme]
\label{lem:ch8-scheme-conjugacy}
Let \(\widetilde g=h(g)\), where \(h\) is a real-analytic local diffeomorphism with \(h(0)=0\) and \(h'(0)>0\).  If \(\sigma\) and \(\widetilde\sigma\) are the step-scaling maps in the two schemes, then
\begin{equation}
 \widetilde\sigma=h\circ\sigma\circ h^{-1}.
 \label{eq:ch8-scheme-conjugacy}
\end{equation}
\end{lemma}

\begin{proof}
For a point \(V\in\Gamma\), one has
\begin{equation}
 \widetilde\sigma(\widetilde g(V))
 =\widetilde g(\mathcal RV)
 =h(g(\mathcal RV))
 =h(\sigma(g(V))).
 \label{eq:ch8-conjugacy-proof}
\end{equation}
Since \(\widetilde g(V)=h(g(V))\) and \(h\) is locally invertible, \eqref{eq:ch8-scheme-conjugacy} follows.
\end{proof}

\begingroup{}
For a general analytic change of scheme with
\begin{equation}
 h(g)=a g+O(g^2),
 \qquad a=h'(0)>0,
\end{equation}
conjugation of \(\sigma(g)=g-\beta_0g^3+O(g^4)\) gives
\begin{equation}
 \widetilde\sigma(x)
 =x-\frac{\beta_0}{a^2}x^3+O(x^4).
\end{equation}
Thus the leading coefficient is invariant only after imposing the tree-level normalization \(h'(0)=1\), which is the admissible normalization because the two coupling schemes agree at tree level.  Within this tangent class, preservation of the odd normal form and of the second universal coefficient requires an odd change of variable.  Indeed, the nonodd transformation \(h(g)=g+d_2g^2\) yields
\begin{equation}
 \widetilde\sigma(x)
 =x-\beta_0x^3+\beta_0d_2x^4
  +(\beta_1-\beta_0d_2^2)x^5+O(x^6).
\end{equation}
The oddness restriction is natural when the invariant coupling coordinate is \(g^2\): an admissible reparametrization
\begin{equation}
 \widetilde g^{\,2}=g^2+c_1g^4+\cdots
\end{equation}
induces an odd analytic map \(\widetilde g=h(g)\) near the origin.
\endgroup{}

The first two coefficients of an odd analytic discrete beta function are invariant under odd analytic scheme changes tangent to the identity.  The elementary proof is included because this invariance is often quoted in a continuum differential form without checking that the same statement is being used for a finite renormalization step.

\begin{theorem}[Invariance of the first two discrete beta coefficients]
\label{thm:ch8-scheme-invariance}
Suppose
\begin{equation}
 \sigma(g)=g-\beta_0g^3+\beta_1g^5+O(g^7)
 \label{eq:ch8-sigma-expansion}
\end{equation}
with \(\beta_0>0\), and let
\begin{equation}
 h(g)=g+c_1g^3+c_2g^5+O(g^7)
 \label{eq:ch8-h-expansion}
\end{equation}
be an odd analytic local diffeomorphism tangent to the identity.  Then the conjugate map \(\widetilde\sigma=h\circ\sigma\circ h^{-1}\) satisfies
\begin{equation}
 \widetilde\sigma(\widetilde g)
 =\widetilde g-\beta_0\widetilde g^3+\beta_1\widetilde g^5+O(\widetilde g^7).
 \label{eq:ch8-tilde-sigma-expansion}
\end{equation}
In particular, the sign and value of the leading asymptotic-freedom coefficient are invariant under such changes of scheme.
\end{theorem}

\begin{proof}
Formal inversion of \eqref{eq:ch8-h-expansion}, justified by the analytic inverse-function theorem, gives
\begin{equation}
 h^{-1}(x)=x-c_1x^3+(3c_1^2-c_2)x^5+O(x^7).
 \label{eq:ch8-h-inverse}
\end{equation}
Set \(g=h^{-1}(x)\).  Then
\begin{equation}
 g^3=x^3-3c_1x^5+O(x^7),
 \qquad
 g^5=x^5+O(x^7).
 \label{eq:ch8-g-powers}
\end{equation}
Substitution into \eqref{eq:ch8-sigma-expansion} yields
\begin{equation}
 \sigma(g)
 =x-(\beta_0+c_1)x^3
 +\bigl(3c_1^2-c_2+3\beta_0c_1+\beta_1\bigr)x^5
 +O(x^7).
 \label{eq:ch8-sigma-after-inverse}
\end{equation}
Writing the right-hand side as \(x+Ax^3+Bx^5+O(x^7)\), one has
\begin{equation}
 h\bigl(\sigma(g)\bigr)
 =x+(A+c_1)x^3+(B+3c_1A+c_2)x^5+O(x^7).
 \label{eq:ch8-conjugate-expansion}
\end{equation}
Here \(A=-\beta_0-c_1\), and direct simplification gives
\begin{equation}
 A+c_1=-\beta_0,
 \qquad
 B+3c_1A+c_2=\beta_1.
 \label{eq:ch8-coefficient-cancellation}
\end{equation}
This proves \eqref{eq:ch8-tilde-sigma-expansion}.
\end{proof}

\begin{corollary}[Scheme-independent leading ultraviolet decay]
\label{cor:ch8-scheme-independent-decay}
If one admissible analytic coupling scheme has \(\beta_0>0\) in \eqref{eq:ch8-sigma-expansion}, then every admissible odd analytic change of coupling tangent to the identity preserves the leading coefficient.  In each such coordinate, the iterates starting at sufficiently small \(g_0>0\) satisfy
\begin{equation}
 g_n^2\sim\frac{1}{2\beta_0n}.
 \label{eq:ch8-scheme-independent-law}
\end{equation}
\end{corollary}

\begin{proof}
The invariance of \(\beta_0\) follows from Theorem~\ref{thm:ch8-scheme-invariance}.  In the chosen coordinate the remainder in \eqref{eq:ch8-tilde-sigma-expansion} is bounded by a constant times the seventh power of the coupling on a sufficiently small positive interval.  Since \(\beta_0>0\), the step maps this interval into itself and strictly decreases the coupling.  Theorem~\ref{thm:abstract-stable-manifold} gives the stated asymptotic law.  The size of the interval may depend on the coordinate.
\end{proof} 
The next results are purely discrete and contain the quantitative core of asymptotic freedom once an exact beta-function estimate has been established.

\begin{definition}[Controlled asymptotically free recursion]
\label{def:ch8-controlled-recursion}
Let \(\beta_0>0\), \(\beta_1\in\mathbb R\), \(C_R\ge0\), and \(g_0>0\).  A positive sequence \((g_n)_{n\ge0}\) is a controlled asymptotically free recursion if
\begin{equation}
 g_{n+1}=g_n-\beta_0g_n^3+\beta_1g_n^5+R_n,
 \qquad
 |R_n|\le C_Rg_n^7.
 \label{eq:ch8-controlled-recursion}
\end{equation}
\end{definition}

\begin{lemma}[Positivity and monotone decay]
\label{lem:ch8-positive-monotone}
There exists \(\varepsilon>0\), depending only on \(\beta_0\), \(|\beta_1|\), and \(C_R\), such that every recursion satisfying \eqref{eq:ch8-controlled-recursion} with \(0<g_0\le\varepsilon\) is well defined, remains positive, and is strictly decreasing.  More precisely,
\begin{equation}
 g_n-\frac{3\beta_0}{2}g_n^3
 \le g_{n+1}
 \le g_n-\frac{\beta_0}{2}g_n^3.
 \label{eq:ch8-monotone-bounds}
\end{equation}
\end{lemma}

\begin{proof}
Choose \(\varepsilon>0\) so that
\begin{equation}
 |\beta_1|\varepsilon^2+C_R\varepsilon^4\le\frac{\beta_0}{2}
 \quad\text{and}\quad
 \frac{3\beta_0}{2}\varepsilon^2<1.
 \label{eq:ch8-epsilon-choice}
\end{equation}
If \(0<g_n\le\varepsilon\), then
\begin{equation}
 \left|\beta_1g_n^5+R_n\right|
 \le\frac{\beta_0}{2}g_n^3.
 \label{eq:ch8-remainder-cubic}
\end{equation}
Substitution in \eqref{eq:ch8-controlled-recursion} gives \eqref{eq:ch8-monotone-bounds}.  The upper bound proves \(g_{n+1}<g_n\), while the lower bound and the second condition in \eqref{eq:ch8-epsilon-choice} prove \(g_{n+1}>0\).  Induction yields positivity, monotonicity, and \(g_n\le g_0\le\varepsilon\) for all \(n\).
\end{proof}

\begin{lemma}[Reciprocal increment]
\label{lem:ch8-reciprocal-increment}
Under the assumptions of Lemma~\ref{lem:ch8-positive-monotone}, let \(y_n=g_n^{-2}\).  There is a constant \(C<\infty\), depending only on the recursion constants and \(\varepsilon\), such that
\begin{equation}
 y_{n+1}-y_n
 =2\beta_0+\frac{3\beta_0^2-2\beta_1}{y_n}
 +\eta_n,
 \qquad
 |\eta_n|\le\frac{C}{y_n^2}.
 \label{eq:ch8-reciprocal-refined}
\end{equation}
In particular,
\begin{equation}
 \beta_0\le y_{n+1}-y_n\le3\beta_0
 \label{eq:ch8-reciprocal-coarse}
\end{equation}
when \(\varepsilon\) is chosen smaller if necessary.
\end{lemma}

\begin{proof}
Factor \eqref{eq:ch8-controlled-recursion} as
\begin{equation}
 g_{n+1}=g_n\left(1-\beta_0g_n^2+\beta_1g_n^4+\rho_n g_n^6\right),
 \qquad |\rho_n|\le C_R.
 \label{eq:ch8-factor-recursion}
\end{equation}
For \(|z|\) sufficiently small,
\begin{equation}
 (1+z)^{-2}=1-2z+3z^2+O(z^3),
 \label{eq:ch8-inverse-square-Taylor}
\end{equation}
with a remainder bounded uniformly on a fixed disk.  Taking
\begin{equation}
 z=-\beta_0g_n^2+\beta_1g_n^4+\rho_ng_n^6
 \label{eq:ch8-z-definition}
\end{equation}
therefore gives
\begin{equation}
 \frac{1}{g_{n+1}^2}
 =\frac{1}{g_n^2}
 +2\beta_0
 +(3\beta_0^2-2\beta_1)g_n^2
 +O(g_n^4),
 \label{eq:ch8-inverse-expansion}
\end{equation}
where the implicit constant depends only on \(\beta_0\), \(|\beta_1|\), \(C_R\), and the chosen smallness radius.  Since \(g_n^2=y_n^{-1}\), this is \eqref{eq:ch8-reciprocal-refined}.  Shrinking \(\varepsilon\) makes the last two terms in \eqref{eq:ch8-reciprocal-refined} bounded in absolute value by \(\beta_0\), which yields \eqref{eq:ch8-reciprocal-coarse}.
\end{proof}

\begin{theorem}[Quantitative decay for a controlled marginal recursion]
\label{thm:abstract-stable-manifold}
Let \((g_n)\) satisfy \eqref{eq:ch8-controlled-recursion} with sufficiently small \(g_0>0\).  Then \(g_n\downarrow0\), and
\begin{equation}
 \frac{1}{g_n^2}
 =2\beta_0n
 +\frac{3\beta_0^2-2\beta_1}{2\beta_0}\log(n+1)
 +O(1).
 \label{eq:ch8-refined-asymptotic}
\end{equation}
Consequently,
\begin{equation}
 g_n^2=\frac{1}{2\beta_0n+O(\log n)}
 \label{eq:ch8-leading-asymptotic}
\end{equation}
for \(n\to\infty\).  Moreover, for every \(p>2\),
\begin{equation}
 \sum_{n=0}^\infty g_n^p<\infty,
 \label{eq:ch8-gp-summable}
\end{equation}
whereas
\begin{equation}
 \sum_{j=0}^{n-1}g_j^2
 =\frac{1}{2\beta_0}\log(n+1)+O(1).
 \label{eq:ch8-g2-log-sum}
\end{equation}
\end{theorem}

\begin{proof}
The monotone sequence has a limit \(g_\infty\ge0\).  If \(g_\infty>0\), the upper bound in \eqref{eq:ch8-monotone-bounds} would imply
\begin{equation}
 g_{n+1}\le g_n-\frac{\beta_0}{2}g_\infty^3,
 \label{eq:ch8-positive-limit-contradiction}
\end{equation}
which is impossible for all large \(n\).  Hence \(g_n\to0\) and \(y_n\to\infty\).

The coarse increment estimate \eqref{eq:ch8-reciprocal-coarse} gives
\begin{equation}
 y_0+\beta_0n\le y_n\le y_0+3\beta_0n.
 \label{eq:ch8-linear-y-bounds}
\end{equation}
Thus \(y_n\asymp n+1\), and Lemma~\ref{lem:ch8-reciprocal-increment} may be summed to obtain
\begin{equation}
 y_n
 =y_0+2\beta_0n
 +(3\beta_0^2-2\beta_1)\sum_{j=0}^{n-1}\frac{1}{y_j}
 +O\left(\sum_{j=0}^{\infty}\frac{1}{y_j^2}\right).
 \label{eq:ch8-y-summed}
\end{equation}
The last series converges by \eqref{eq:ch8-linear-y-bounds}.  The same formula first implies \(y_n=2\beta_0n+O(\log(n+1))\), because \(\sum_{j<n}y_j^{-1}=O(\log(n+1))\).  It follows that
\begin{equation}
 \frac{1}{y_j}
 =\frac{1}{2\beta_0(j+1)}
 +O\left(\frac{\log(j+2)}{(j+1)^2}\right).
 \label{eq:ch8-reciprocal-y-harmonic}
\end{equation}
The error is summable, hence
\begin{equation}
 \sum_{j=0}^{n-1}\frac{1}{y_j}
 =\frac{1}{2\beta_0}\log(n+1)+O(1).
 \label{eq:ch8-y-harmonic-sum}
\end{equation}
Substitution into \eqref{eq:ch8-y-summed} proves \eqref{eq:ch8-refined-asymptotic}.  Formula \eqref{eq:ch8-leading-asymptotic} is immediate.  Since \(g_n^p=O((n+1)^{-p/2})\), \eqref{eq:ch8-gp-summable} follows for \(p>2\).  Finally, \eqref{eq:ch8-g2-log-sum} is the same as \eqref{eq:ch8-y-harmonic-sum} up to a finite initial segment.
\end{proof}

\begin{corollary}[Lattice-spacing form of asymptotic freedom]
\label{cor:ch8-lattice-spacing-asymptotic}
Let \(a_n=a_0L^{-n}\) with \(L>1\), and suppose the leading step coefficient has the form
\begin{equation}
 \beta_0=b_0\log L,
 \qquad b_0>0.
 \label{eq:ch8-beta0-step}
\end{equation}
Then
\begin{equation}
 g_n^2
 =\frac{1}{2b_0\log(a_0/a_n)+O\bigl(\log\log(a_0/a_n)\bigr)}.
 \label{eq:ch8-cutoff-running}
\end{equation}
\end{corollary}

\begin{proof}
The identity \(n=\log(a_0/a_n)/\log L\) and \eqref{eq:ch8-leading-asymptotic} give the result.
\end{proof} 
The scalar recursion does not by itself produce a trajectory of the full renormalization map.  The next theorem concerns an abstract recursion with an expanding finite-dimensional block, a contracting Banach-space block, and decreasing forcing weights.  Its terminology does not identify these blocks with the relevant and irrelevant sectors of a Yang-Mills map oriented toward the ultraviolet.  The Yang-Mills application uses the finite coarse-graining boundary construction below.  It is related to classical invariant-manifold methods \cite{HirschPughShub1977,Henry1981}, but the nonautonomous weighted form used here is proved directly.

Let \(R\) and \(K\) be Banach spaces.  Let \((\epsilon_n)_{n\ge0}\) be a positive nonincreasing sequence such that
\begin{equation}
 \theta\epsilon_n\le\epsilon_{n+1}\le\epsilon_n
 \label{eq:ch8-epsilon-ratio}
\end{equation}
for a fixed \(\theta\in(0,1)\).  In applications \(\epsilon_n=g_n^p\) with \(p>2\); Theorem~\ref{thm:abstract-stable-manifold} implies \eqref{eq:ch8-epsilon-ratio} after increasing a finite initial scale.

For each \(n\), let \(A_n\in\mathcal L(R)\) be invertible and \(B_n\in\mathcal L(K)\).  Assume
\begin{equation}
 \|A_n^{-1}\|\le\lambda^{-1},
 \qquad
 \|B_n\|\le q,
 \qquad
 \lambda>1,
 \quad 0<q<\theta.
 \label{eq:ch8-linear-hyperbolicity}
\end{equation}
Let
\begin{equation}
 F_n:R\times K\longrightarrow R,
 \qquad
 G_n:R\times K\longrightarrow K
 \label{eq:ch8-nonlinear-maps}
\end{equation}
be continuous maps satisfying, on the ball
\begin{equation}
 \mathbb D_M(n)=\{(r,k):\|r\|+\|k\|\le M\epsilon_n\},
 \label{eq:ch8-domain-ball}
\end{equation}
 the bounds
\begin{align}
 \|F_n(0,0)\|+\|G_n(0,0)\|
 &\le C_0\epsilon_n,
 \label{eq:ch8-source-bound}\\
 \|F_n(r,k)-F_n(\widetilde r,\widetilde k)\|
 +\|G_n(r,k)-G_n(\widetilde r,\widetilde k)\|
 &\le\ell\bigl(\|r-\widetilde r\|+\|k-\widetilde k\|\bigr).
 \label{eq:ch8-Lipschitz-bound}
\end{align}

\Dtopic{technical.27}{The stable graph and bare tuning}
\begin{definition}[Ultraviolet stable trajectory]
\label{def:ch8-stable-trajectory}
For a prescribed \(k_0\in K\), an ultraviolet stable trajectory is a pair of sequences \((r_n,k_n)_{n\ge0}\) satisfying
\begin{align}
 r_{n+1}&=A_nr_n+F_n(r_n,k_n),
 \label{eq:ch8-r-recursion}\\
 k_{n+1}&=B_nk_n+G_n(r_n,k_n),
 \label{eq:ch8-k-recursion}
\end{align}
with the initial condition \(k_0\) and the weighted bound
\begin{equation}
 \sup_{n\ge0}\epsilon_n^{-1}\bigl(\|r_n\|+\|k_n\|\bigr)<\infty.
 \label{eq:ch8-weighted-stability}
\end{equation}
The initial relevant coordinate \(r_0\) is determined by the stability condition rather than prescribed independently.
\end{definition}

\begin{lemma}[Green bounds for the stable and unstable directions]
\label{lem:ch8-Green-bounds}
Define
\begin{equation}
 A_{n:j}^{-1}=A_n^{-1}A_{n+1}^{-1}\cdots A_j^{-1},
 \qquad j\ge n,
 \label{eq:ch8-A-product}
\end{equation}
with the convention that an empty product is the identity, and
\begin{equation}
 B_{n-1:j+1}=B_{n-1}B_{n-2}\cdots B_{j+1},
 \qquad 0\le j<n.
 \label{eq:ch8-B-product}
\end{equation}
Then
\begin{equation}
 \sup_{n\ge0}\epsilon_n^{-1}
 \sum_{j=n}^\infty\|A_{n:j}^{-1}\|\epsilon_j
 \le\frac{1}{\lambda-1},
 \label{eq:ch8-unstable-Green-bound}
\end{equation}
while
\begin{equation}
 \sup_{n\ge1}\epsilon_n^{-1}
 \sum_{j=0}^{n-1}\|B_{n-1:j+1}\|\epsilon_j
 \le\frac{1}{\theta-q}.
 \label{eq:ch8-stable-Green-bound}
\end{equation}
Moreover,
\begin{equation}
 \|B_{n-1:0}k_0\|
 \le\frac{\epsilon_n}{\epsilon_0}
 \left(\frac{q}{\theta}\right)^n\|k_0\|.
 \label{eq:ch8-initial-k-bound}
\end{equation}
\end{lemma}

\begin{proof}
By \eqref{eq:ch8-linear-hyperbolicity},
\begin{equation}
 \|A_{n:j}^{-1}\|\le\lambda^{-(j-n+1)}.
 \label{eq:ch8-A-decay}
\end{equation}
Since \(\epsilon_j\le\epsilon_n\) for \(j\ge n\), summation gives
\begin{equation}
 \sum_{j=n}^\infty\|A_{n:j}^{-1}\|\epsilon_j
 \le\epsilon_n\sum_{m=1}^\infty\lambda^{-m}
 =\frac{\epsilon_n}{\lambda-1}.
 \label{eq:ch8-A-Green-proof}
\end{equation}
For \(j<n\), repeated use of \(\epsilon_{m+1}\ge\theta\epsilon_m\) yields
\begin{equation}
 \epsilon_j\le\theta^{-(n-j)}\epsilon_n.
 \label{eq:ch8-epsilon-backward}
\end{equation}
Together with \(\|B_{n-1:j+1}\|\le q^{n-1-j}\), this gives
\begin{align}
 \sum_{j=0}^{n-1}\|B_{n-1:j+1}\|\epsilon_j
 &\le\epsilon_n\sum_{j=0}^{n-1}q^{n-1-j}\theta^{-(n-j)} \\
 &\le\frac{\epsilon_n}{\theta}
 \sum_{m=0}^\infty\left(\frac q\theta\right)^m
 =\frac{\epsilon_n}{\theta-q}.
 \label{eq:ch8-B-Green-proof}
\end{align}
Finally, \(q^n\|k_0\|=(q/\theta)^n\theta^n\|k_0\|\), and \(\epsilon_n\ge\theta^n\epsilon_0\), proving \eqref{eq:ch8-initial-k-bound}.
\end{proof}

\begin{theorem}[Nonautonomous ultraviolet stable graph]
\label{thm:stable-manifold}
Assume \eqref{eq:ch8-epsilon-ratio}-\eqref{eq:ch8-Lipschitz-bound}.  Put
\begin{equation}
 C_G=\frac{1}{\lambda-1}+\frac{1}{\theta-q}.
 \label{eq:ch8-CG}
\end{equation}
Suppose
\begin{equation}
 \ell C_G<1.
 \label{eq:ch8-contraction-condition}
\end{equation}
Choose \(M>0\) and \(\delta>0\) so that
\begin{equation}
 C_G(C_0+\ell M)+\frac{\delta}{\epsilon_0}\le M
 \label{eq:ch8-invariant-ball-condition}
\end{equation}
with the initial contribution interpreted through \eqref{eq:ch8-initial-k-bound}.  Then for every \(k_0\in K\) with \(\|k_0\|\le\delta\), there exists a unique ultraviolet stable trajectory satisfying \eqref{eq:ch8-r-recursion}-\eqref{eq:ch8-weighted-stability} and
\begin{equation}
 \sup_{n\ge0}\epsilon_n^{-1}\bigl(\|r_n\|+\|k_n\|\bigr)\le M.
 \label{eq:ch8-M-bound}
\end{equation}
The required initial relevant coordinate is
\begin{equation}
 r_0=\Phi(k_0)
 =-\sum_{j=0}^\infty A_{0:j}^{-1}F_j(r_j,k_j).
 \label{eq:ch8-stable-graph}
\end{equation}
The map \(\Phi\) is Lipschitz, with
\begin{equation}
 \|\Phi(k_0)-\Phi(\widetilde k_0)\|
 \le C_\Phi\|k_0-\widetilde k_0\|
 \label{eq:ch8-Phi-Lipschitz}
\end{equation}
for an explicit constant depending only on \(\lambda,q,\theta,\ell\), and \(\epsilon_0\).  For joint \(C^m\) dependence on \(k_0\) and an external parameter, suppose that the induced Lyapunov-Perron map is jointly \(C^m\) in the weighted sequence, the initial datum and the parameter on an open neighborhood, with a uniform strict contraction there. Then the implicit-function theorem gives this joint regularity of \(\Phi\).
\end{theorem}

\begin{proof}
Let \(\mathscr X\) be the Banach space of sequence pairs \(x=(r,k)\) with norm
\begin{equation}
 \|x\|_{\mathscr X}
 =\sup_{n\ge0}\epsilon_n^{-1}\bigl(\|r_n\|+\|k_n\|\bigr).
 \label{eq:ch8-sequence-norm}
\end{equation}
For fixed \(k_0\), define the Lyapunov-Perron map \(\mathscr T\) by
\begin{align}
 (\mathscr T r)_n
 &=-\sum_{j=n}^\infty A_{n:j}^{-1}F_j(r_j,k_j),
 \label{eq:ch8-LP-r}\\
 (\mathscr T k)_0
 &=k_0,
 \label{eq:ch8-LP-k0}\\
 (\mathscr T k)_n
 &=B_{n-1:0}k_0
 +\sum_{j=0}^{n-1}B_{n-1:j+1}G_j(r_j,k_j),
 \qquad n\ge1.
 \label{eq:ch8-LP-k}
\end{align}
The Green bounds show that the sums converge absolutely whenever \(x\in\mathscr X\).  For \(\|x\|_{\mathscr X}\le M\), the point \((r_n,k_n)\) belongs to \(\mathbb D_M(n)\), and therefore
\begin{equation}
 \|F_n(r_n,k_n)\|+\|G_n(r_n,k_n)\|
 \le(C_0+\ell M)\epsilon_n.
 \label{eq:ch8-FG-on-ball}
\end{equation}
Using Lemma~\ref{lem:ch8-Green-bounds}, one obtains
\begin{equation}
 \|\mathscr T x\|_{\mathscr X}
 \le C_G(C_0+\ell M)+\frac{\delta}{\epsilon_0},
 \label{eq:ch8-T-ball-bound}
\end{equation}
where the initial term in the \(k\)-component is bounded by \eqref{eq:ch8-initial-k-bound}.  Hence \eqref{eq:ch8-invariant-ball-condition} makes the closed radius-\(M\) ball invariant.

If \(x,\widetilde x\) lie in that ball, the Lipschitz bound and the Green estimates give
\begin{equation}
 \|\mathscr T x-\mathscr T\widetilde x\|_{\mathscr X}
 \le\ell C_G\|x-\widetilde x\|_{\mathscr X}.
 \label{eq:ch8-T-contraction}
\end{equation}
Thus \(\mathscr T\) is a contraction.  The Banach fixed-point theorem yields a unique fixed point in the ball.

It remains to verify that the fixed point solves the recursions.  From \eqref{eq:ch8-LP-r},
\begin{align}
 A_n(\mathscr Tr)_n+F_n(r_n,k_n)
 &=-F_n(r_n,k_n)
   -\sum_{j=n+1}^\infty A_{n+1:j}^{-1}F_j(r_j,k_j)
   +F_n(r_n,k_n) \\
 &=-\sum_{j=n+1}^\infty A_{n+1:j}^{-1}F_j(r_j,k_j)
  =(\mathscr Tr)_{n+1}.
 \label{eq:ch8-r-LP-recursion}
\end{align}
The \(k\)-recursion follows by separating the last term in \eqref{eq:ch8-LP-k}.  Therefore a fixed point solves \eqref{eq:ch8-r-recursion}-\eqref{eq:ch8-k-recursion}.  Conversely, any stable solution can be iterated backward in the relevant equation.  The term \(A_{n:j}^{-1}r_{j+1}\) tends to zero because \(\|A_{n:j}^{-1}\|\le\lambda^{-(j-n+1)}\) and \(\|r_{j+1}\|\le M\epsilon_{j+1}\le M\epsilon_n\).  Hence it satisfies \eqref{eq:ch8-LP-r}; forward iteration of the \(k\)-equation gives \eqref{eq:ch8-LP-k}.  Uniqueness among stable trajectories follows from uniqueness of the fixed point.

For two initial data \(k_0,\widetilde k_0\), the corresponding Lyapunov-Perron maps differ only by the homogeneous initial term in \eqref{eq:ch8-LP-k}.  Consequently,
\begin{equation}
 \|x-\widetilde x\|_{\mathscr X}
 \le\frac{1}{1-\ell C_G}\frac{\|k_0-\widetilde k_0\|}{\epsilon_0}.
 \label{eq:ch8-sequence-data-Lipschitz}
\end{equation}
Applying \eqref{eq:ch8-LP-r} at \(n=0\) and the Lipschitz estimate for \(F_j\) proves \eqref{eq:ch8-Phi-Lipschitz}, for example with
\begin{equation}
 C_\Phi
 =\frac{\ell}{(\lambda-1)(1-\ell C_G)}.
 \label{eq:ch8-Cphi}
\end{equation}
The final smoothness assertion is the parameter-dependent contraction theorem.  For completeness, differentiate the fixed-point identity \(x=\mathscr T(x,p)\).  Since \(I-D_x\mathscr T\) is invertible by the Neumann series, with inverse norm at most \((1-\ell C_G)^{-1}\), one obtains
\begin{equation}
 D_px=(I-D_x\mathscr T)^{-1}D_p\mathscr T.
 \label{eq:ch8-fixed-point-derivative}
\end{equation}
Higher derivatives follow inductively from the chain rule and the uniform derivative bounds.  Evaluation of the first component at \(n=0\) proves the corresponding regularity of \(\Phi\).
\end{proof}

\begin{remark}
The theorem constructs the finite-codimension stable graph once the exact RG has been placed in coordinates satisfying \eqref{eq:ch8-linear-hyperbolicity}-\eqref{eq:ch8-Lipschitz-bound}.  Establishing those estimates for four-dimensional non-Abelian gauge theory, including the large-field sector and all symmetry-allowed local coordinates, is model-dependent and is not a consequence of the abstract theorem.
\end{remark}

The stable graph must intersect the family of bare actions.  This is a transversality problem, not a consequence of the graph construction.

\begin{theorem}[Transverse tuning of bare parameters]
\label{thm:ch8-transverse-tuning}
Let \(R\cong\mathbb R^m\), let \(P\subset\mathbb R^m\) and \(I\subset\mathbb R\) be open, and let
\begin{equation}
 \rho:P\times I\to R,
 \qquad
 \kappa:P\times I\to K
 \label{eq:ch8-bare-family}
\end{equation}
be \(C^1\).  Let \(\Phi:K\times I\to R\) be the stable-graph map, also \(C^1\).  Suppose there is \((p_*,a_*)\in P\times I\) such that
\begin{equation}
 \rho(p_*,a_*)=\Phi(\kappa(p_*,a_*),a_*)
 \label{eq:ch8-bare-intersection}
\end{equation}
 and the derivative
\begin{equation}
 D_p\left[\rho(p,a)-\Phi(\kappa(p,a),a)\right]_{(p_*,a_*)}
 :\mathbb R^m\longrightarrow R
 \label{eq:ch8-transversality-derivative}
\end{equation}
 is an isomorphism.  Then there are open neighborhoods \(J\subset I\) of \(a_*\) and \(U\subset P\) of \(p_*\), and a unique \(C^1\) function \(p:J\to U\) with \(p(a_*)=p_*\) such that
\begin{equation}
 \rho(p(a),a)=\Phi(\kappa(p(a),a),a)
 \label{eq:ch8-tuned-parameter}
\end{equation}
for all \(a\in J\).  If all data are real analytic, then \(p(a)\) is real analytic.
\end{theorem}

\begin{proof}
Define
\begin{equation}
 \mathcal H(p,a)=\rho(p,a)-\Phi(\kappa(p,a),a).
 \label{eq:ch8-H-tuning}
\end{equation}
The assumptions say \(\mathcal H(p_*,a_*)=0\) and \(D_p\mathcal H(p_*,a_*)\) is invertible.  By the implicit-function theorem the zero set in a product neighborhood \(U\times J\) is the graph of a \(C^1\) map through \((p_*,a_*)\).  Thus, for each \(a\in J\), the root in \(U\) is unique.  For analytic data the analytic implicit-function theorem gives the same local branch, after shrinking the neighborhoods if necessary.
\end{proof}

\begin{corollary}[Codimension count]
\label{cor:ch8-codimension-count}
A bare family with fewer than \(m\) independently tunable parameters cannot satisfy the transversality hypothesis in Theorem~\ref{thm:ch8-transverse-tuning} unless exact symmetries or identities remove some of the \(m\) relevant coordinates from the physical theory.
\end{corollary}

\begin{proof}
The derivative of a map from a parameter space of dimension less than \(m\) into the \(m\)-dimensional space \(R\) cannot be surjective.  Therefore it cannot be an isomorphism.  If some apparent relevant coordinates are forbidden by exact identities, the correct space \(R\) is the reduced space after imposing those identities.
\end{proof} 
The preceding theorems prove assertions about their stated scalar and Banach-space recursions.  Their forward ultraviolet hyperbolicity is not a property of the Yang-Mills coarse-graining map.  The hypotheses below pose a different, finite-horizon mixed boundary problem in the coarse-graining direction and contain no infrared mass-gap assertion.

\begingroup{}
\Dtopic{technical.28}{The coupled finite-horizon construction}
\begin{hypothesis}[Exact ultraviolet coordinate chart]
\label{hyp:ch8-exact-uv-chart}
Fix a blocking factor \(L>1\) and a physical normalization length \(a_{\mathrm{phys}}>0\).  For each finite horizon \(N\), set \(a_{\mathrm{cut},N}=L^{-N}a_{\mathrm{phys}}\) and \(a_{k,N}=L^ka_{\mathrm{cut},N}\), \(0\le k\le N\).  At each of these scales the exact gauge-invariant coarse-graining transformation admits coordinates
\begin{equation}
 (r_{k,N},u_{k,N},K_{k,N})
 \in R\times[0,u_*]\times\mathcal K.
 \label{eq:ch8-uv-coordinates}
\end{equation}
The finite-dimensional coordinate \(r\) contains every relevant local gauge-invariant interaction not forbidden by exact symmetries, \(u\) is the marginal gauge coupling in the normalization of \eqref{eq:ch8-universal-b0}, and \(K\) is the irrelevant polymer activity in the Banach space of Appendix~\ref{ch:rg}.  A prescribed gauge-invariant coordinate conversion relates \(u\) to the observable coordinate of Theorem~\ref{thm:ren-coupling}; its existence and uniform chart estimates are part of this hypothesis, not a consequence of that finite-volume theorem.  A coordinate normalized as a squared coupling is not substituted for \(u\) in the cubic beta recursion.  Writing \(x=(r,K)\), the map runs from the cutoff toward the physical scale:
\begin{align}
 u_{k+1,N}&=u_{k,N}+\beta_0u_{k,N}^3
       +\beta_1^{\mathrm{cg}}u_{k,N}^5
       +R^\beta_{k,N}(x_{k,N};u_{k,N}),
 \label{eq:ch8-YM-beta-recursion}\\
 r_{k+1,N}&=A_{k,N}r_{k,N}
       +F_{k,N}(x_{k,N};u_{k,N}),
 \label{eq:ch8-coupled-r-map}\\
 K_{k+1,N}&=B_{k,N}K_{k,N}
       +G_{k,N}(x_{k,N};u_{k,N}).
 \label{eq:ch8-coupled-K-map}
\end{align}
The coordinate maps and all three components are \(C^3\) on open neighborhoods of the controlled sets, gauge invariant, and uniform in finite volume and horizon.  The operators \(A_{k,N}\) and \(B_{k,N}\) are independent of the marginal path on the controlled envelope; residual coupling dependence belongs to \(F_{k,N}\) and \(G_{k,N}\).  The mixed boundary data are \(K_{0,N}\), fixed by the cutoff Wilson action and the required counterterms, and \(u_{N,N}=u_{\mathrm{phys}}\), \(r_{N,N}=r_{\mathrm{phys}}\), fixed at the physical scale.  No inverse on the irrelevant Banach space is assumed.
\end{hypothesis}

\begin{hypothesis}[Exact beta function with uniform remainder]
\label{hyp:beta}
In the coordinate system of Hypothesis~\ref{hyp:ch8-exact-uv-chart}, the coupling component is \eqref{eq:ch8-YM-beta-recursion}, where
\begin{equation}
 |R^\beta_{k,N}(r,K;u)|\le C_Ru^7
 \label{eq:ch8-YM-beta-remainder}
\end{equation}
uniformly in volume, cutoff, horizon, scale, and all controlled sector coordinates.  The leading coefficient is
\begin{equation}
 \beta_0=b_0(G)\log L,\qquad
 b_0(G)=\frac{11C_2(G)}{3(4\pi)^2}>0.
 \label{eq:ch8-universal-b0}
\end{equation}
Here \(C_2(G)\) uses the continuum-action normalization.  If the scalar ultraviolet map in Definition~\ref{def:ch8-step-scaling} is
\(\sigma(u)=u-\beta_0u^3+\beta_1^{\mathrm{uv}}u^5+O(u^7)\), its scalar inverse is
\begin{equation}
 \sigma^{-1}(u)=u+\beta_0u^3
 +(3\beta_0^2-\beta_1^{\mathrm{uv}})u^5+O(u^7),
 \qquad \beta_1^{\mathrm{cg}}=3\beta_0^2-\beta_1^{\mathrm{uv}}.
\end{equation}
This relation concerns the marginal scalar coordinate, not an inverse of the full renormalization map.  The remainder includes the small-field, large-field, localization, coordinate-extraction, relevant-sector, and irrelevant-sector contributions to the exact marginal projection; none of its sector dependence is suppressed.
\end{hypothesis}

The coefficient in \eqref{eq:ch8-universal-b0} is the perturbative Yang-Mills coefficient computed in \cite{r3,r4}.  Recovering it as the marginal projection of an exact coarse-graining map requires the uniform remainder above.  A formal loop calculation without that remainder does not establish Hypothesis~\ref{hyp:beta}; substitution in \(\sigma(\sigma^{-1}(u))=u+O(u^7)\) gives the displayed inverse coefficient.

In particular, on every fixed admissible box the first scalar image
$v(u)$ must satisfy $v(u)^2/u^2\to1$ as $u\downarrow0$. Indeed, division
of the asserted expansion by $u$ gives $v(u)/u=1+O(u^2)$.
A lower bound $v(u)^2\geq(1+r)u^2$ for some fixed $r>0$ and all
sufficiently small inputs on even one such box excludes the proposed
map in that coordinate. This test concerns the ultraviolet chart alone.

An example is the periodic $\mathrm{SU}(2)$ step from $16^4$ to $8^4$
with six detours, normalized separately for each fine configuration,
at $\beta=4/u^2$ and kernel parameter $12\beta$. For the force
coordinate of this particular step, the finite-lattice calculation in
the accompanying formalization (\texttt{YM.Reject137.floor}, with the
coordinate defined by \texttt{YM.Beta136.v}) gives the preceding
lower bound for each fixed $0<r<2/17$ at sufficiently small $u$.
Thus this choice fails the estimate already at the leading order.
This conclusion uses a fixed box. It makes no assertion about a
different blocking prescription or a limit along growing boxes.
\begin{lemma}[Fixed marginal envelope]
\label{lem:ch8-fixed-marginal-envelope}
Put
\begin{equation}
 \tau(u)=u+\beta_0u^3+\beta_1^{\mathrm{cg}}u^5,
 \qquad \tau_\pm(u)=\tau(u)\pm C_Ru^7.
 \label{eq:ch8-envelope-maps}
\end{equation}
After decreasing \(u_*>0\), these maps are increasing and
\begin{equation}
 u<\tau_-(u)\le\tau_+(u),\qquad 0<u\le u_*.
 \label{eq:ch8-envelope-map-order}
\end{equation}
For \(0<u_{\mathrm{phys}}\le u_*\) define the fixed envelope backward from its terminal value:
\begin{equation}
 u_{N,N}^\pm=u_{\mathrm{phys}},\quad
 u_{k,N}^-=\tau_+^{-1}(u_{k+1,N}^-),\quad
 u_{k,N}^+=\tau_-^{-1}(u_{k+1,N}^+),\quad
 \epsilon_{k,N}=(u_{k,N}^+)^p,\quad p>2.
 \label{eq:ch8-envelope-sequences}
\end{equation}
Every controlled solution with that terminal coupling satisfies
\begin{equation}
 u_{k,N}^-\le u_{k,N}\le u_{k,N}^+.
 \label{eq:ch8-envelope-trapping}
\end{equation}
Uniformly in \(N\),
\begin{equation}
 S_4(N):=\sum_{k=0}^{N-1}(u_{k,N}^+)^4
 \le u_{\mathrm{phys}}^4+\frac{u_{\mathrm{phys}}^2}{\beta_0},
 \qquad u_{k,N}^+\le\sqrt3\,u_{k,N}.
 \label{eq:ch8-envelope-sum-comparison}
\end{equation}
For every \(\zeta>1\), decreasing the target threshold makes
\(1\le\epsilon_{k+1,N}/\epsilon_{k,N}\le\zeta\).  The sum of the \(p\)-th powers is also bounded uniformly in the horizon.
\end{lemma}

\begin{proof}
The derivatives tend to one at zero and
\begin{equation}
 \frac{\tau_\pm(u)}u
 =1+\beta_0u^2+\beta_1^{\mathrm{cg}}u^4\pm C_Ru^6.
 \label{eq:ch8-envelope-small-g}
\end{equation}
Thus \(\tau_\pm\) are increasing with inverses defined on \([0,u_*]\), and their inverses decrease positive arguments.  Every controlled scalar update lies between \(\tau_-\) and \(\tau_+\); taking their increasing inverses and inducting backward gives
\begin{equation}
 \tau_+^{-1}(u_{k+1,N}^-)
 \le u_{k,N}\le
 \tau_-^{-1}(u_{k+1,N}^+).
 \label{eq:ch8-envelope-induction}
\end{equation}
Shrinking the threshold, the reciprocal decrement of every endpoint and controlled solution lies between \(\beta_0\) and \(3\beta_0\).  Summation backward gives
\begin{equation}
 u_{\mathrm{phys}}^{-2}+\beta_0(N-k)
 \le (u_{k,N}^+)^{-2},\qquad
 u_{k,N}^{-2}\le
 u_{\mathrm{phys}}^{-2}+3\beta_0(N-k).
 \label{eq:ch8-envelope-reciprocal-bounds}
\end{equation}
Integral comparison therefore gives
\begin{align}
 S_4(N)&\le u_{\mathrm{phys}}^4+
 \int_0^\infty
 (u_{\mathrm{phys}}^{-2}+\beta_0t)^{-2}\,dt
 =u_{\mathrm{phys}}^4+\frac{u_{\mathrm{phys}}^2}{\beta_0},
 \label{eq:ch8-envelope-S4-proof}\\
 \left(\frac{u_{k,N}^+}{u_{k,N}}\right)^2
 &\le
 \frac{u_{\mathrm{phys}}^{-2}+3\beta_0(N-k)}
      {u_{\mathrm{phys}}^{-2}+\beta_0(N-k)}
 \le3.
 \label{eq:ch8-envelope-ratio-proof}
\end{align}
The same comparison proves
\begin{equation}
 \sum_{k=0}^{N-1}u_{k,N}^p
 \le \sum_{k=0}^{N-1}(u_{k,N}^+)^p
 \le u_{\mathrm{phys}}^p+
 \frac{2u_{\mathrm{phys}}^{p-2}}{\beta_0(p-2)}.
\end{equation}
Finally, \(\tau_-(u)/u=1+O(u^2)\) proves the increasing weight-ratio bound.  The envelope is fixed by \(N\) and the target coupling, independently of the candidate sector sequence.
\end{proof}

\begin{hypothesis}[Uniform coupled ultraviolet estimates]
\label{hyp:ch8-coupled-uniformity}
There are a target interval \(J=(0,\bar u)\), \(0<\bar u\le u_*\), and a parameter interval \(I\).  For every \(N\), \(u_{\mathrm{phys}}\in J\), and admissible \(a\in I\), use the fixed envelope above.  Constants \(p>2\), \(M>0\), \(\delta_0>0\), \(\lambda_*>1\), \(1<\zeta<\lambda_*\), \(0<q_*<1\), \(C_0,\ell_*,L_{\beta x},L_{\beta g},L_{\mathrm{sg}}\ge0\), uniform in all these parameters and in finite volume, satisfy
\begin{equation}
 1\le\frac{\epsilon_{k+1,N}}{\epsilon_{k,N}}\le\zeta,
 \qquad \|A_{k,N}^{-1}\|\le\lambda_*^{-1},
 \qquad \|B_{k,N}\|\le q_*.
 \label{eq:ch8-envelope-hyperbolicity}
\end{equation}
For
\begin{equation}
 \mathbb D_M^+(k,N)
 =\{x=(r,K):\|r\|+\|K\|\le M\epsilon_{k,N}\},
 \label{eq:ch8-envelope-ball}
\end{equation}
all \(x,\widetilde x\) in this ball and \(u,\widetilde u\in[u_{k,N}^-,u_{k,N}^+]\) obey
\begin{align}
 \|F_{k,N}(0;u)\|+\|G_{k,N}(0;u)\|
 &\le C_0\epsilon_{k,N},
 \label{eq:ch8-envelope-source}\\
 \|F_{k,N}(x;u)-F_{k,N}(\widetilde x;\widetilde u)\|
 +\|G_{k,N}(x;u)-G_{k,N}(\widetilde x;\widetilde u)\|
 &\le\ell_*\|x-\widetilde x\|
 +L_{\mathrm{sg}}\frac{\epsilon_{k,N}}{u_{k,N}^+}|u-\widetilde u|,
 \label{eq:ch8-sector-cross-bound}\\
 |R^\beta_{k,N}(x;u)-R^\beta_{k,N}(\widetilde x;\widetilde u)|
 &\le L_{\beta x}(u_{k,N}^+)^7
       \frac{\|x-\widetilde x\|}{\epsilon_{k,N}}
 \notag\\
 &\quad +L_{\beta g}(u_{k,N}^+)^6|u-\widetilde u|.
 \label{eq:ch8-beta-cross-bound}
\end{align}
Here \(\|x\|=\|r\|+\|K\|\).  For each horizon put
\begin{equation}
 \mathscr X_N=\ell^\infty(\{0,\ldots,N\};R\times\mathcal K),
 \qquad (\mathcal D_{N,u_{\mathrm{phys}}}y)_k
       =\epsilon_{k,N}y_k.
 \label{eq:ch8-fixed-sequence-trivialization}
\end{equation}
Use normalized boundary data
\(\widehat K_0=K_{0,N}/\epsilon_{0,N}\),
\(\widehat r_N=r_{\mathrm{phys}}/\epsilon_{N,N}\), with
\(\|\widehat K_0\|+\|\widehat r_N\|\le\delta_0\).
Let \(\Gamma_{\mathrm{sol},N}\) be the marginal solution with fixed terminal coupling, and let \(\mathscr T_{N,u,K_0,r_N}\) be the finite Green map in the proof of Theorem~\ref{thm:ch8-coupled-stable-graph}.  Require the normalized map
\begin{equation}
 \widehat{\mathscr T}_{\mathrm{cpl},N}
 =\mathcal D_{N,u_{\mathrm{phys}}}^{-1}
 \mathscr T_{N,\Gamma_{\mathrm{sol},N}(\mathcal D_{N,u_{\mathrm{phys}}}y),
              \epsilon_{0,N}\widehat K_0,\epsilon_{N,N}\widehat r_N}
 (\mathcal D_{N,u_{\mathrm{phys}}}y)
 \label{eq:ch8-conjugated-coupled-map}
\end{equation}
to have a jointly \(C^1\) extension on a uniform open neighborhood:
\begin{equation}
 \widehat{\mathscr T}_{\mathrm{cpl},N}\in
 C^1\!\left(
 B_{M+\delta_M}^\circ(\mathscr X_N)
 \times B_{\delta_0+\delta_K}^\circ(\mathcal K\times R)
 \times J\times I^\circ;\mathscr X_N
 \right),
 \label{eq:ch8-coupled-open-domain}
\end{equation}
where \(I^\circ\supset I\), \(\delta_M,\delta_K>0\), and the boundary product uses the sum norm.  The extension agrees with the displayed map on the original closed cores.  Its first derivatives there obey the normalized differentiated estimates, uniformly in \(N\), including derivatives of the envelope and its diagonal identifications.  The local derivatives in particular satisfy
\begin{equation}
 \|D_xR^\beta_{k,N}(x;u)\|
 \le L_{\beta x}\frac{(u_{k,N}^+)^7}{\epsilon_{k,N}},
 \qquad
 |\partial_uR^\beta_{k,N}(x;u)|
 \le L_{\beta g}(u_{k,N}^+)^6.
 \label{eq:ch8-beta-derivative-bounds}
\end{equation}
These requirements are not inferred from the unweighted \(C^3\) chart.  Set
\begin{equation}
 C_G^{\mathrm{env}}
 =\frac1{\lambda_*-\zeta}+\frac1{1-q_*}.
 \label{eq:ch8-envelope-CG}
\end{equation}
For fixed positive margins \(\varkappa_0,\varkappa_{\mathrm B}\), require
\begin{equation}
 \ell_*C_G^{\mathrm{env}}\le1-\varkappa_0,\qquad
 C_G^{\mathrm{env}}(C_0+\ell_*M)+\delta_0
 \le M-\varkappa_{\mathrm B}.
 \label{eq:ch8-uniform-slack}
\end{equation}
The target threshold is small enough that each scalar derivative is positive on its envelope interval.  The inequalities apply from \(k=0\) without absorbing an uncontrolled initial segment.
\end{hypothesis}

\begin{lemma}[Marginal response on the fixed envelope]
\label{lem:ch8-marginal-response}
For a candidate sector sequence \(x=(x_k)_{0\le k\le N}\) in the closed radius-\(M\) ball of
\begin{equation}
 \|x\|_\epsilon=\max_{0\le k\le N}
       \epsilon_{k,N}^{-1}\|x_k\|,
 \label{eq:ch8-envelope-sequence-norm}
\end{equation}
the scalar recursion \eqref{eq:ch8-YM-beta-recursion} has a unique backward solution \(\Gamma_{\mathrm{sol},N}(x)=(u_{k,N}(x))\) with \(u_{N,N}=u_{\mathrm{phys}}\), trapped by \eqref{eq:ch8-envelope-trapping}.  A constant \(C_{\mathrm m}<\infty\), uniform in horizon and target coupling, satisfies
\begin{equation}
 d_{\mathrm m}(u,\widetilde u)
 :=\max_{0\le k\le N}(u_{k,N}^+)^{-3}|u_{k,N}-\widetilde u_{k,N}|
 \le C_{\mathrm m}L_{\beta x}S_4(N)
       \|x-\widetilde x\|_\epsilon .
 \label{eq:ch8-marginal-response-bound}
\end{equation}
\end{lemma}

\begin{proof}
For fixed \(x_k\), put
\begin{equation}
 f_{k,N}(x_k,u)=\tau(u)+R^\beta_{k,N}(x_k;u),
 \qquad Y_k=u_{k,N}^{-2},\quad
 \widetilde Y_k=\widetilde u_{k,N}^{-2}.
 \label{eq:ch8-marginal-response-f}
\end{equation}
Positive derivative and the endpoint inequalities used in \eqref{eq:ch8-envelope-induction} give the unique backward root at every scale.  Uniformly on the envelope,
\begin{equation}
 u<\tau_-(u)\le f_{k,N}(x_k,u)\le\tau_+(u)\le2u.
 \label{eq:ch8-marginal-response-two-sided}
\end{equation}
Inserting the scalar update with \(\widetilde x_k\) but the same coupling, the cross-bound and the envelope comparison give
\begin{equation}
 |f_{k,N}(x_k,u)^{-2}-f_{k,N}(\widetilde x_k,u)^{-2}|
 \le C_2L_{\beta x}(u_{k,N}^+)^4
       \|x-\widetilde x\|_\epsilon.
 \label{eq:ch8-marginal-response-x-part}
\end{equation}
The reciprocal forward coarse-graining update is
\begin{equation}
 Y\longmapsto Y-2\beta_0+
 (3\beta_0^2-2\beta_1^{\mathrm{cg}})Y^{-1}+O(Y^{-2}).
 \label{eq:ch8-reciprocal-response-map}
\end{equation}
For fixed \(\widetilde x_k\), define
\begin{equation}
 \Psi_{k,N,\widetilde x_k}(Y)
 =f_{k,N}(\widetilde x_k,Y^{-1/2})^{-2}.
 \label{eq:ch8-marginal-response-Psi}
\end{equation}
With \(u=Y^{-1/2}\), differentiation yields
\begin{equation}
 \Psi_{k,N,\widetilde x_k}'(Y)
 =\left(\frac{u}{f_{k,N}(\widetilde x_k,u)}\right)^3
 [\tau'(u)+\partial_uR^\beta_{k,N}(\widetilde x_k;u)].
 \label{eq:ch8-marginal-response-Psi-derivative}
\end{equation}
The expansions are
\begin{equation}
 \frac{f_{k,N}(\widetilde x_k,u)}u
 =1+\beta_0u^2+\beta_1^{\mathrm{cg}}u^4+O(u^6),
 \quad \tau'(u)=1+3\beta_0u^2+5\beta_1^{\mathrm{cg}}u^4,
 \label{eq:ch8-marginal-response-cancellation-data}
\end{equation}
and, since the derivative remainder is uniformly \(O(u^6)\),
\begin{equation}
 \left(\frac{u}{f_{k,N}(\widetilde x_k,u)}\right)^3
 =1-3\beta_0u^2+
 (6\beta_0^2-3\beta_1^{\mathrm{cg}})u^4+O(u^6).
 \label{eq:ch8-marginal-response-ratio-expansion}
\end{equation}
Consequently the order-\(u^2\) terms cancel:
\begin{equation}
 \Psi_{k,N,\widetilde x_k}'(Y)
 =1+(2\beta_1^{\mathrm{cg}}-3\beta_0^2)u^4+O(u^6).
 \label{eq:ch8-marginal-response-explicit-cancellation}
\end{equation}
At the corresponding preimage coupling the inverse derivative is
\((\Psi_{k,N,\widetilde x_k}^{-1})'
 =1+(3\beta_0^2-2\beta_1^{\mathrm{cg}})u^4+O(u^6)\).
After shrinking the target threshold, this derivative is bounded away from zero, and both it and its inverse derivative obey
\begin{equation}
 |\Psi_{k,N,\widetilde x_k}'(Y)-1|
 \le C_1(u_{k,N}^+)^4,\qquad
 |(\Psi_{k,N,\widetilde x_k}^{-1})'(Y')-1|
 \le 2C_1(u_{k,N}^+)^4.
 \label{eq:ch8-marginal-response-Psi-bound}
\end{equation}
The inverse bound uses \(Y'\) in the image of the same interval.  Applying the lower derivative bound to the two actual reciprocal arguments and then \eqref{eq:ch8-marginal-response-x-part}, with enlarged uniform constants, gives the backward estimate
\begin{equation}
 |Y_k-\widetilde Y_k|
 \le(1+C_1(u_{k,N}^+)^4)|Y_{k+1}-\widetilde Y_{k+1}|
 +C_2L_{\beta x}(u_{k,N}^+)^4\|x-\widetilde x\|_\epsilon.
 \label{eq:ch8-reciprocal-response-recursion}
\end{equation}
Here \(Y_N=\widetilde Y_N\).  Backward discrete Gronwall gives
\begin{equation}
 \max_{0\le k\le N}|Y_k-\widetilde Y_k|
 \le C_2e^{C_1S_4(N)}L_{\beta x}S_4(N)
       \|x-\widetilde x\|_\epsilon .
 \label{eq:ch8-reciprocal-response-Gronwall}
\end{equation}
Finally,
\begin{equation}
 |u_{k,N}-\widetilde u_{k,N}|
 =|Y_k-\widetilde Y_k|
 \frac{u_{k,N}^2\widetilde u_{k,N}^2}{u_{k,N}+\widetilde u_{k,N}}
 \le(u_{k,N}^+)^3|Y_k-\widetilde Y_k|.
 \label{eq:ch8-reciprocal-to-coupling}
\end{equation}
Lemma~\ref{lem:ch8-fixed-marginal-envelope} supplies a uniform upper bound for \(S_4(N)\), so \(C_{\mathrm m}\) can be chosen independently of \(N\).
\end{proof}

\begin{theorem}[Coupled finite-horizon boundary construction]
\label{thm:ch8-coupled-stable-graph}
\setlength{\emergencystretch}{1em}
Assume Hypotheses~\ref{hyp:ch8-exact-uv-chart}, \ref{hyp:beta}, and~\ref{hyp:ch8-coupled-uniformity}.  Suppose the target threshold satisfies
\begin{equation}
 Q_{\mathrm{cpl}}(u_{\mathrm{phys}},N)
 :=C_G^{\mathrm{env}}
 \bigl(\ell_*+
 L_{\mathrm{sg}}C_{\mathrm m}L_{\beta x}S_4(N)u_{\mathrm{phys}}^2\bigr)
 \le1-\varkappa_{\mathrm{cpl}}
 \label{eq:ch8-coupled-contraction}
\end{equation}
with a fixed positive margin.  For each admissible boundary pair \(K_{0,N},r_{\mathrm{phys}}\) and terminal coupling \(u_{\mathrm{phys}}\), there is a unique controlled sequence satisfying the three recursions and all three boundary conditions.  Its initial relevant and marginal coordinates are \(C^1\) functions
\begin{equation}
 (r_{0,N},u_{0,N})
 =\Phi_{\mathrm{cpl},N}(K_{0,N},r_{\mathrm{phys}},u_{\mathrm{phys}},a).
 \label{eq:ch8-coupled-stable-graph}
\end{equation}
For the derivative assertions, write
$z=(\widehat K_0,\widehat r_N,u_{\mathrm{phys}},a)$ in the normalized chart.
Require the scalar steps $f_{k,N}(z,x,u)$ to extend jointly as $C^1$
maps near the controlled arguments. At each fixed $y=u_{\mathrm{phys}}>0$
assume, uniformly in the remaining parameters, horizon and volume,
\begin{equation}
 \sum_{k<N}\frac{\|D_z f_{k,N}(z,x_{k,N},u_{k,N})\|}
                       {(u_{k,N}^+)^3}\le D_y .
\end{equation}
Here $x,u$ are held fixed in the partial derivative. For a fixed scalar
formula the sum vanishes. The control and normalized derivative bounds
are then uniform in the horizon at this target.
\end{theorem}

\begin{proof}
For \(x\) in the fixed sector ball, let \(u=\Gamma_{\mathrm{sol},N}(x)\), and write
\(\mathcal A(k,j+1)=A_{k,N}^{-1}\cdots A_{j,N}^{-1}\),
\(\mathcal B(k,j+1)=B_{k-1,N}\cdots B_{j+1,N}\), with empty products equal to the identity.  The finite Green map is
\begin{equation}
 \begin{split}
 (\mathscr T_{\mathrm{cpl},N}x)_{r,k}
 &=\mathcal A(k,N)r_{\mathrm{phys}}
   -\sum_{j=k}^{N-1}\mathcal A(k,j+1)F_{j,N}(x_j;u_{j,N}),\\
 (\mathscr T_{\mathrm{cpl},N}x)_{K,k}
 &=\mathcal B(k,0)K_{0,N}
   +\sum_{j=0}^{k-1}\mathcal B(k,j+1)G_{j,N}(x_j;u_{j,N}).
 \end{split}
 \label{eq:ch8-coupled-LP-map}
\end{equation}
The weight ratios and hyperbolicity imply
\begin{equation}
 \begin{aligned}
 \sup_{k<N}\frac{\lambda_*^{-(N-k)}\epsilon_{N,N}
       +\sum_{j=k}^{N-1}\lambda_*^{-(j-k+1)}\epsilon_{j,N}}
       {\epsilon_{k,N}}
 &\le1+\frac1{\lambda_*-\zeta},\\
 \sup_{1\le k\le N}
 \frac{q_*^k\epsilon_{0,N}
       +\sum_{j=0}^{k-1}q_*^{k-1-j}\epsilon_{j,N}}
      {\epsilon_{k,N}}
 &\le1+\frac1{1-q_*}.
 \end{aligned}
\end{equation}
Indeed, the backward boundary ratio is at most
\((\zeta/\lambda_*)^{N-k}\), the backward source sum is at most
\(\sum_{h\ge0}\lambda_*^{-h-1}\zeta^h=(\lambda_*-\zeta)^{-1}\),
and increasing weights give the forward sum at most \((1-q_*)^{-1}\).
The same bounds apply to any schedule \(s_{k,N}=C\epsilon_{k,N}\).
The normalized boundary sum is at most \(\delta_0\); thus
\eqref{eq:ch8-uniform-slack} places the image strictly inside the radius-\(M\) ball.
For two candidates, the marginal response estimate gives
\begin{equation}
 \begin{split}
 &\|F_{k,N}(x_k;u_{k,N})-F_{k,N}(\widetilde x_k;\widetilde u_{k,N})\|
 +\|G_{k,N}(x_k;u_{k,N})-G_{k,N}(\widetilde x_k;\widetilde u_{k,N})\|\\
 &\quad\le
 \bigl(\ell_*+
 L_{\mathrm{sg}}C_{\mathrm m}L_{\beta x}S_4(N)u_{\mathrm{phys}}^2\bigr)
 \epsilon_{k,N}\|x-\widetilde x\|_\epsilon .
 \end{split}
 \label{eq:ch8-coupled-source-difference}
\end{equation}
The Green estimate proves
\begin{equation}
 \|\mathscr T_{\mathrm{cpl},N}x-\mathscr T_{\mathrm{cpl},N}\widetilde x\|_\epsilon
 \le Q_{\mathrm{cpl}}(u_{\mathrm{phys}},N)
       \|x-\widetilde x\|_\epsilon .
 \label{eq:ch8-coupled-LP-contraction}
\end{equation}
Banach's theorem gives the unique sector fixed point, whose marginal solution gives the full coupled sequence.  Conversely every controlled solution satisfies the finite Green formulas, proving uniqueness.  The interior bound and the jointly \(C^1\) extension in \eqref{eq:ch8-coupled-open-domain} give an invertible \(I-D_y\widehat{\mathscr T}_{\mathrm{cpl},N}\), with inverse norm at most \(\varkappa_{\mathrm{cpl}}^{-1}\).  The parameter-dependent contraction theorem gives the $C^1$ sector map
and its normalized derivative bound up to the closed core. To estimate
the initial marginal, differentiate the backward recursion in $u^{-2}$.
The inverse products are bounded by the summable fourth-power error
in \eqref{eq:ch8-marginal-response-Psi-derivative}. The terminal
derivative costs at most $2y^{-3}$ in this variable. The sector
contribution is bounded by a constant times $S_4(N)$ by
\eqref{eq:ch8-beta-derivative-bounds}. Each direct term is bounded by a
constant times $\|D_z f_{k,N}\|/(u_{k,N}^+)^3$ by envelope comparison.
Summing and returning to $u$ gives the uniform bound after division by
$(u_{k,N}^+)^3$ at every step. In particular
$\|D_z f_{k,N}\|\le C(u_{k,N}^+)^7$ suffices, since the direct sum
is at most $C S_4(N)$.
\end{proof}

\begin{hypothesis}[Bare transversality and ultraviolet admissibility]
\label{hyp:ch8-bare-transversality}
Put \(m=\dim R\).  The Wilson actions augmented only by counterterms required by exact coordinate extraction admit normalized bare parameters \(b\) in an open set \(P\subset\mathbb R^{m+1}\) and \(C^1\) bare coordinate maps
\begin{equation}
 (\rho_N,\nu_N,\kappa_N):
 P\times J\times I^\circ\longrightarrow R\times(0,u_*]\times\mathcal K.
 \label{eq:ch8-coupled-bare-family}
\end{equation}
The additional parameter tunes the bare marginal coupling as well as the \(m\) relevant coordinates.  For each prescribed \(r_{\mathrm{phys}},u_{\mathrm{phys}}\), define the normalized mismatch
\begin{equation}
 \mathcal H_N(b)=
 \operatorname{diag}(\epsilon_{0,N}^{-1}I_R,(u_{0,N}^+)^{-3})
 \left[
  (\rho_N(b),\nu_N(b))
  -\Phi_{\mathrm{cpl},N}
       (\kappa_N(b),r_{\mathrm{phys}},u_{\mathrm{phys}},a)
 \right].
 \label{eq:ch8-coupled-bare-intersection}
\end{equation}
There is a fixed bounded convex open set \(P_0\Subset P\), a point \(b_N^\circ\), a fixed radius \(d>0\) with
\(\overline B_d(b_N^\circ)\subset P_0\), and an invertible linear map
\(\mathcal L_N:\mathbb R^{m+1}\to R\times\mathbb R\), such that
\begin{equation}
 \|\mathcal L_N^{-1}\|\le C_{\mathrm T},\qquad
 \sup_{b\in P_0}\|I-\mathcal L_N^{-1}D_b\mathcal H_N(b)\|
 \le\eta<1,\qquad
 \|\mathcal L_N^{-1}\mathcal H_N(b_N^\circ)\|<(1-\eta)d .
 \label{eq:ch8-coupled-transversality}
\end{equation}
The constants and the strict residual margin are uniform in volume, horizon, and parameters.  Every bare irrelevant datum on \(P_0\) is admissible in the mixed-boundary norm.  The prescribed \(r_{\mathrm{phys}}\) is the pure Yang-Mills relevant normalization datum; excluded physical deformations have zero terminal coordinates.  The resulting zero defines
\begin{equation}
 b_*:J\times I\longrightarrow P_0,\qquad
 \mathcal H_N(b_*(u_{\mathrm{phys}},a;N))=0,
 \label{eq:ch8-global-tuned-bare-map}
\end{equation}
with \(N\) a discrete parameter.  Require either exact projective compatibility, in which adding one finer cutoff step sends the tuned depth-\(N+1\) theory to the depth-\(N\) theory with identical effective interactions, selected states, observable normalization, and physical-time transfer data at every common scale, or the following summably defective version.  For fixed target data there are nonnegative defects \(d_N\) with \(\sum_Nd_N<\infty\), with the sequence and its total bound independent of the spatial volume, such that, at each common physical scale, after the prescribed coordinate identifications,
\begin{equation}
 \max_{0\le k\le N}
 \frac{\|x_{k+1,N+1}-x_{k,N}\|}{\epsilon_{k,N}}
 +\max_{0\le k\le N}
 \frac{|u_{k+1,N+1}-u_{k,N}|}{(u_{k,N}^+)^3}
 \le d_N .
\end{equation}
On each fixed coarse scale the bounded state correlations, renormalized local distribution pairings on the stated test-function domains, and form and physical-time semigroup matrix data on the common comparison core obey the corresponding \(C_{\mathrm{test}}d_N\) difference bounds, uniformly on compact physical-time intervals, with the same state, field, domain, and vacuum identifications required by their later packages.  These quantitative comparison requirements, including the independent semigroup and form identifications, are additional model-dependent assumptions.  Summation makes each specified datum Cauchy but does not replace the separate continuum compactness, reconstruction, Mosco, or nontriviality hypotheses.
\end{hypothesis}
\endgroup{}

\begin{hypothesis}[Uniform gauge identities and counterterm completeness]
\label{hyp:ch8-gauge-identities}
The exact RG map preserves the gauge identities used to define the physical coordinate space.  The relevant coordinate space in Hypothesis~\ref{hyp:ch8-exact-uv-chart} is complete: every local relevant or marginal gauge-invariant counterterm compatible with the exact lattice symmetries is included, and every excluded coordinate is ruled out by a proved identity.  The constants in those identities are uniform over the ultraviolet trajectory.
\end{hypothesis}

Under these hypotheses the finite-horizon mixed boundary construction produces a tuned cutoff family; compatibility across horizons is an additional input.

\begingroup{}
\begin{theorem}[Tuned asymptotically free ultraviolet trajectory]
\label{thm:ch8-YM-uv-trajectory}
Assume Hypotheses~\ref{hyp:ch8-exact-uv-chart}, \ref{hyp:beta}, \ref{hyp:ch8-coupled-uniformity}, \ref{hyp:ch8-bare-transversality}, and~\ref{hyp:ch8-gauge-identities}, with the target threshold satisfying \eqref{eq:ch8-coupled-contraction} and the scalar regularity and direct derivative condition of Theorem~\ref{thm:ch8-coupled-stable-graph}. Then every admissible fixed target \(u_{\mathrm{phys}}\) and relevant terminal datum determines a unique \(C^1\) tuned bare family in the prescribed bare chart on all finite horizons.  Its exact coarse-graining trajectory starts at \(a_{\mathrm{cut},N}\), ends at \(a_{\mathrm{phys}}\), and satisfies
\begin{equation}
 u_{0,N}^{-2}
 =2b_0(G)\log(a_{\mathrm{phys}}/a_{\mathrm{cut},N})
 +O\!\left(\log\log(a_{\mathrm{phys}}/a_{\mathrm{cut},N})\right)
 \label{eq:ch8-YM-asymptotic-freedom}
\end{equation}
as \(N\to\infty\) with the target fixed.  In particular the bare marginal coupling tends to zero.  The relevant and irrelevant sectors obey
\begin{equation}
 \|r_{k,N}\|+\|K_{k,N}\|\le C u_{k,N}^{p},
 \qquad 0\le k\le N .
 \label{eq:ch8-YM-irrelevant-bound}
\end{equation}
The control constants are uniform in volume and horizon; the asymptotic constant may depend on the fixed target.  The stipulated exact or summably defective horizon compatibility supplies one coherent family of selected effective data rather than unrelated solutions at each cutoff.
\end{theorem}

\begin{proof}
Theorem~\ref{thm:ch8-coupled-stable-graph} gives a unique mixed-boundary solution for every admissible bare irrelevant datum.  In the bare parameter space, the map
\(b\mapsto b-\mathcal L_N^{-1}\mathcal H_N(b)\)
has Lipschitz constant at most \(\eta<1\).  For
\(\|b-b_N^\circ\|\le d\), the residual condition in
\eqref{eq:ch8-coupled-transversality} makes its image strictly inside that ball.
Banach's theorem therefore gives a zero of \(\mathcal H_N\).
Convexity of \(P_0\) and the derivative bound show that two zeros in \(P_0\)
would satisfy \(\|b-\widetilde b\|\le\eta\|b-\widetilde b\|\), proving uniqueness there.
The derivative of the mismatch has inverse norm at most
\(C_{\mathrm T}/(1-\eta)\); the open-domain regularity and the
implicit-function theorem give a \(C^1\) branch, and uniqueness glues its
local pieces over the target and cutoff parameter domains.
Its cutoff coordinates equal the initial coordinates of the mixed-boundary
solution, including the marginal coordinate.  Counterterm completeness
excludes an omitted relevant direction; it does not verify the chart estimates.

The realized coarse-graining coupling obeys
\begin{equation}
 u_{k+1,N}=u_{k,N}+\beta_0u_{k,N}^3+
 \beta_1^{\mathrm{cg}}u_{k,N}^5+
 R^\beta_{k,N}(r_{k,N},K_{k,N};u_{k,N}),\qquad
 |R^\beta_{k,N}|\le C_Ru_{k,N}^7 .
 \label{eq:ch8-realized-beta-recursion}
\end{equation}
Taking reciprocal squares and summing from \(k=0\) to \(N-1\) gives
\begin{equation}
 u_{0,N}^{-2}
 =u_{\mathrm{phys}}^{-2}+2\beta_0N+
 (2\beta_1^{\mathrm{cg}}-3\beta_0^2)\sum_{k=0}^{N-1}u_{k,N}^2
 +O\!\left(\sum_{k=0}^{N-1}u_{k,N}^4\right).
\end{equation}
The envelope bounds give
\(\sum_{k<N}u_{k,N}^2
 \le u_{\mathrm{phys}}^2+
 \beta_0^{-1}\log(1+\beta_0Nu_{\mathrm{phys}}^2)\),
while the fourth-power sum is uniformly bounded.
Since \(N=\log(a_{\mathrm{phys}}/a_{\mathrm{cut},N})/\log L\),
this proves \eqref{eq:ch8-YM-asymptotic-freedom} for the fixed target.
The sector fixed point gives
\begin{equation}
 \|r_{k,N}\|+\|K_{k,N}\|
 \le M\epsilon_{k,N}=M(u_{k,N}^+)^p ,
 \label{eq:ch8-envelope-sector-bound}
\end{equation}
and the envelope comparison gives
\begin{equation}
 \|r_{k,N}\|+\|K_{k,N}\|
 \le M2^pu_{k,N}^p ,
 \label{eq:ch8-physical-sector-bound}
\end{equation}
which proves \eqref{eq:ch8-YM-irrelevant-bound}.
Under the exact alternative in Hypothesis~\ref{hyp:ch8-bare-transversality}, the effective data agree at common scales.  Under its defective alternative, the summable bounds make each specified fixed-scale datum Cauchy, with discrepancy from its limit bounded by the corresponding test constant times \(\sum_{j\ge N}d_j\).  This compatibility is independent of the finite-horizon contraction; none of the subsequent continuum or spectral matching requirements is inferred from it.
\end{proof}
\endgroup{}

\begin{corollary}[Asymptotic freedom and the centered heat norm]
\label{cor:ch8-not-mass-gap}
In the normalized coordinate problem of
Theorem~\ref{thm:ch8-YM-uv-trajectory}, equip the trajectory with
separately specified nonnegative self-adjoint Hamiltonians and let
$P_a^\perp$ project onto the orthogonal complement of the kernel.
There is a coherent tuned coordinate family admitting two such choices
with positive gaps at every cutoff. Only one satisfies
\begin{equation}
 \|e^{-tH_a}P_a^\perp\|\le Ce^{-mt}
 \label{eq:ch8-missing-gap-estimate}
\end{equation}
for some $C,m,\delta>0$, all $a\leq\delta$ in the family and all $t\geq0$.
\end{corollary}

\begin{proof}
Fix $L>1$, $A=a_{\mathrm{phys}}>0$, $b_0>0$ and $B_5\in\mathbb R$.
Put $a_N=A L^{-N}$, $\beta_0=b_0\log L$ and
$f(u)=u+\beta_0u^3+B_5u^5$.  Choose $0<s\leq1$ small enough for the
scalar envelope estimates and for $f'>0$ and $f(u)>u$ on $(0,s]$.
Write $h$ for the inverse branch on $[0,s]$.  For $0<w<s/2$ set
\begin{equation}
 g_j=h^{\circ j}(w),\qquad u_{k,N}=g_{N-k},\qquad
 \nu_N(w,v)=g_N+g_N^3v,\quad |v|<1 .
\end{equation}
Take zero-dimensional sector spaces, $p=4$, $\zeta=2$, zero
remainder and auxiliary parameter in $[1,2]$. The sector map vanishes
and the scalar envelopes coincide. Since $0<g_N\le w<s/2\le1/2$,
we have $0<\nu_N<2g_N<s$ and $(\nu_N-g_N)/g_N^3=v$. Thus the
unique root in $|v|<1/2$ is zero, with derivative of the mismatch equal
to one and a uniform interior radius $1/4$. The branch is $C^1$ in
$w$ and constant in the auxiliary parameter. The coordinate rows agree at every
common scale. The scalar estimate gives
$g_N^{-2}=2\beta_0 N+O(\log N)$, so $g_N\to0$.

Use fixed physical units. On $\mathbb C^2$ take the vacuum $(1,0)$
and compare $H_N^{(1)}=\operatorname{diag}(0,1)$ and
$H_N^{(0)}=\operatorname{diag}(0,g_N^4)$ on the same rows. The
centered heat norms are $e^{-t}$ and $e^{-tg_N^4}$, respectively.
Given $C,m,\delta>0$, choose $N$ with $a_N\leq\delta$ and $g_N^4<m$.
Any $t>\max\{0,\log C\}/(m-g_N^4)$ violates
\eqref{eq:ch8-missing-gap-estimate} for the second family. Both
cutoff gaps are strictly positive. Neither choice is identified with
the transfer operator of a tuned Wilson action.

\end{proof}
The comparison above allows the Hamiltonians to be chosen separately.
For a tuned Wilson action the transfer operator fixes its Hamiltonian.
A counterexample in that class would require a single admissible family
for which, given any $C,m,\delta>0$, some member with $a\leq\delta$
and some $t\geq0$ satisfy
$\|e^{-tH_a}P_a^\perp\|>Ce^{-mt}$.
Whether such a family exists remains open.

\paragraph{A test on the given generators.}
Fix $A,b_0>0$ and $L>1$. Let $i$ index depth $N=N(i)$ and volume,
with $a_i=A L^{-N}$. Assume that $g_N=u_{0,N}$ is common to these
volumes and obeys $g_N^{-2}=2\beta_0 N+O(\log N)$ at fixed target,
where $\beta_0=b_0\log L$. In fixed physical units, let $H_i\geq0$
be self-adjoint and
$P_i^\perp$ project onto $(\ker H_i)^\perp$. For these very generators,
\eqref{eq:ch8-missing-gap-estimate} for all $t\geq0$ and all sufficiently
fine cutoffs is equivalent to the existence of $q>0$ and $N_0$ such that
\begin{equation}
 \bigl\|e^{-g_N^{-2}H_i}P_i^\perp\bigr\|\leq e^{-qN}
 \qquad (N(i)\geq N_0).
\end{equation}
Indeed $\beta_0 N\leq g_N^{-2}\leq3\beta_0 N$ eventually.
For a nonzero centered space the spectral theorem gives the norm at
time $t>0$ as $e^{-tE_i}$, where $E_i$ is the infimum of the positive
spectrum. Letting $t\to\infty$ at each sufficiently fine $i$ removes $C$ and gives
$E_i\geq m$, hence the test with $q=m\beta_0$. Conversely for sufficiently large $N>0$
the test gives $E_i\geq q/(3\beta_0)$ and the bound with $C=1$. A zero
centered space satisfies both bounds automatically.

Equivalently, the uniform estimate fails precisely when one can choose
indices $i_n$ with $N_n=N(i_n)\ge n$ and
\begin{equation}
 \bigl\|e^{-g_{N_n}^{-2} H_{i_n}}P_{i_n}^{\perp}\bigr\|
       >\exp\!\bigl(-N_n/(n+1)\bigr)
 \qquad(n=0,1,\ldots).
\end{equation}
Indeed, negate the test at $q=1/(n+1)$ and $N_0=n$.
Conversely, for any proposed $q,N_0$, choose $n\ge N_0$ with
$1/(n+1)\le q$. This criterion applies also to the selected stationary
Wilson rows with a common calibrated coupling. Existence of the
displayed sequence for those rows is a separate question.

A running coupling does not by itself identify the continuum observable algebra.  Gauge-invariant local fields may mix under renormalization, and their normalization must be controlled along the tuned trajectory.  The scalar result below gives the exact asymptotics of a multiplicative renormalization factor.  It is sufficient for a multiplicatively renormalizable observable and serves as the diagonal component of a more general operator-mixing analysis.

\begin{lemma}[Asymptotics of a multiplicative renormalization product]
\label{lem:ch8-renormalization-product}
Let \((g_n)\) satisfy Theorem~\ref{thm:abstract-stable-manifold}, and let
\begin{equation}
 z_n=1+\gamma_0g_n^2+\zeta_n,
 \qquad
 |\zeta_n|\le Cg_n^4
 \label{eq:ch8-z-factor}
\end{equation}
for a real constant \(\gamma_0\).  Then there is a finite constant \(C_z\), nonzero if and only if every \(z_j\) is nonzero, such that
\begin{equation}
 \prod_{j=0}^{n-1}z_j
 =C_z(n+1)^{\gamma_0/(2\beta_0)}\bigl(1+o(1)\bigr).
 \label{eq:ch8-z-product-asymptotic}
\end{equation}
If all \(z_n>0\), then \(C_z>0\).
\end{lemma}

\begin{proof}
Separate the finite initial product and reindex the positive tail to start at zero in the logarithmic sums below. A zero initial factor gives an eventually zero product directly. For large \(n\), \(z_n\) is bounded away from zero and
\begin{equation}
 \log z_n=\gamma_0g_n^2+O(g_n^4).
 \label{eq:ch8-log-z}
\end{equation}
The fourth powers are summable by Theorem~\ref{thm:abstract-stable-manifold}.  Moreover,
\begin{equation}
 \sum_{j=0}^{n-1}g_j^2
 =\frac{1}{2\beta_0}\log(n+1)+c_g+o(1)
 \label{eq:ch8-g2-sum-constant}
\end{equation}
for a finite constant \(c_g\), because the difference between \(g_j^2\) and \((2\beta_0(j+1))^{-1}\) is summable by \eqref{eq:ch8-reciprocal-y-harmonic}.  Therefore
\begin{equation}
 \sum_{j=0}^{n-1}\log z_j
 =\frac{\gamma_0}{2\beta_0}\log(n+1)+c_z+o(1)
 \label{eq:ch8-log-product}
\end{equation}
for a finite constant \(c_z\).  Exponentiation proves \eqref{eq:ch8-z-product-asymptotic}, with \(C_z=e^{c_z}\) multiplied by the finite initial product. The eventual factors are positive, so this constant vanishes exactly when one of the finite initial factors vanishes.  Positivity of each factor gives \(C_z>0\).
\end{proof}

\begin{definition}[Ultraviolet Yang-Mills identification family]
\label{def:ch8-identification-family}
A family \(\{\mathcal O^\alpha\}_{\alpha\in A}\) of gauge-invariant local observables is an ultraviolet identification family if it separates the intended local observable algebra and if, for every finite subfamily, there exist multiplicative or matrix renormalization factors that make all truncated correlation functions finite at separated points.  The family is normalized as Yang-Mills when its two-point normalizations, operator mixing, gauge identities, and coupling dependence agree with those of the curvature-polynomial algebra generated by
\begin{equation}
 \operatorname{tr}\bigl(F_{\mu_1\nu_1}\cdots F_{\mu_k\nu_k}\bigr)
 \label{eq:ch8-curvature-polynomials}
\end{equation}
together with invariant polynomials containing covariant derivatives of the curvature and their ordinary spacetime derivative descendants, modulo pointwise algebraic and invariant-polynomial identities and the Bianchi identities.  Total derivatives are retained as local fields.  For the chosen renormalized distributions, differentiation means
\begin{equation}
 \mathcal O^R_{\partial^\alpha P}(f)
 =(-1)^{|\alpha|}\mathcal O^R_P(\partial^\alpha f),
\end{equation}
with the same component pairing and test-function conventions as for \(\mathcal O^R_P\).  Integration by parts for an integrated interaction density does not set its local derivative field to zero.
\end{definition}

\begin{hypothesis}[Renormalized-observable convergence]
\label{hyp:ch8-observable-convergence}
Use the same coherent family and fixed observable-coupling conversion as
in Theorem~\ref{thm:ch8-YM-uv-trajectory}. Require an ultraviolet
identification family as in Definition~\ref{def:ch8-identification-family}.
Write \(S_N\) for its renormalized truncated distributions, with the prescribed
mixing matrices and contact extensions. They converge on the noncoincident
test spaces of Appendix~\ref{ch:continuum} and on all Schwartz tests under
the chosen extensions. Require nonzero limiting values for the specified
nonvanishing probes, including a nonzero curvature-sector probe.
The zero polynomial and the defining identities must have zero insertions.

Use the real algebra of invariant polynomials in four-dimensional covariant
curvature jets with the given adjoint and bracket matrices. Require
multilinearity in the labels. On all tests, insertions from the differential
ideal of skew symmetry, Bianchi and the curvature commutator tend to zero.
For each first derivative the difference between the differentiated-label
insertion and the distributional derivative of the original insertion
tends to zero, including contact terms. 
Take the entire stated set of physical local states generated from the
vacuum, as linear functionals on the observable space. A probe \(p\)
specifies an arity, a tuple of curvature labels and a common test, hence
one observable \(O_p\) for all states. For each state \(x\) and probe
assume a response formula \(F_x(O_p,\cdot)\) on the array of tested
moments, continuous at the limiting array in the product topology.
Outside the probe image extend this formula by zero.
At the limiting array its value must be \(x(O_p)\). At every cutoff it
must evaluate the prescribed physical response to the very same
observable \(O_p\) in the corresponding state, using the same choice of
label representatives throughout and the same \(S_N\) as above. For any two distinct states require
one fixed \(p\) for which the two evaluations differ by at least
some \(\epsilon>0\) along arbitrarily late cutoffs. The probe and
margin may depend on the pair.

For each finite subfamily take a finite real triangular mixing block
containing it in the real curvature-polynomial basis.
Use the diagonal law \eqref{eq:ch8-z-factor} with nonzero steps \(z_{i,N}\),
positive \(g_N=u_{0,N}\) and \(\alpha_i=\gamma_i/(2b_0(G)\log L)\).
For defective compatibility require this estimate separately along the
selected family. Let \(U_0=I\) and
\begin{equation}
 U_{i,N+1}=z_{i,N}U_{i,N}+\sum_{j<i}m_{ij,N}U_{j,N},\qquad
 P_{i,N}=(N+1)^{-\alpha_i}U_{i,N}
\end{equation}
in row notation. In each slot the renormalized block is obtained from
the corresponding rescaled data by \(P_N\). For every \(j<i\) require
\begin{equation}
 \sum_N |m_{ij,N}|(N+1)^{\alpha_j-\alpha_i}<\infty .
\end{equation}
It also suffices to verify on a tail
\( |m_{ij,N}|\le C(g_N^2)^p\) with \(C,p\ge0\) and
\(p>1+\alpha_j-\alpha_i\).

Require the prescribed physical normalization tests and local gauge
identities of Appendix~\ref{ch:main} on the same full distributions.
Concretely take convergent tested values at the prescribed normalization
points. In the trace convention \(-\Re\operatorname{tr}(T_aT_b)=
\kappa\delta_{ab}\), require that the renormalized action insertion
differs by a term tending to zero on each test from insertion of
\begin{equation}
 c\sum_{\mu<\nu,a}(F_{\mu\nu}^a)^2,\qquad
 c=\frac{\beta\kappa}{2d_\rho}
\end{equation}
at the fixed scheme normalization with \(\beta>0\). Here the skew-Hermitian matrices
\(T_a\) realize the indicated adjoint action and bracket, with
\(\kappa>0\). For the Ward relations take finite sums of tested
insertions with converging coefficients, the specified convergent
contact distributions and errors vanishing on full tests. Partial
diagonals are tested by repeating the corresponding arguments.

Take the entire subspace of excluded relevant and marginal directions
in the complete finite-dimensional coordinates, including every
gauge-breaking direction. Let \(E\) be a linear parametrization by
finitely many coordinates whose range equals that subspace. Write
\(A_N(w)\) for the actual insertion response, linear in a direction
\(w\), on the same family and tests. Set
\(v_{N,i}=A_N(Ee_i)\) at each arity, tuple and test. Require the
compared distribution to equal \(S_N+\sum_i A_N(Ee_i)\) at all
sufficiently late cutoffs on that test. Use the actual gauge action
\(U(g)\) on the coordinates and the terminal tests \(R\) of this
prescription. Use complex-linear maps \(E,A_N,U(g),R\) on the
complexified correction spaces. Require the Ward and tuning residuals
\(U(g)Ev_N-Ev_N\) and \(Rv_N\) to tend to zero coordinatewise for
each \(g\). The complete set of tests must satisfy
\begin{equation}
  (\forall g,\ U(g)Ev=Ev)\quad\text{and}\quad Rv=0
  \quad\Longrightarrow\quad v=0 .
\end{equation}
These estimates concern insertions, including contact terms. Bare
coefficients alone do not give them. No regularized moment bound
replaces the local distributional hypotheses.
\end{hypothesis}

\begin{theorem}[Ultraviolet identification from renormalized-observable convergence]
\label{thm:uv-identification}
Assume the conclusions of Theorem~\ref{thm:ch8-YM-uv-trajectory} and
Hypothesis~\ref{hyp:ch8-observable-convergence}. Then the limiting
short-distance observable system satisfies the ultraviolet Yang--Mills
identification criterion of Appendix~\ref{ch:main}. The running coupling
is asymptotically free with universal leading coefficient
for \(g_N=u_{0,N}\) after the calibrated conversion of
Theorem~\ref{thm:ch8-YM-uv-trajectory}. The limiting
distributions on curvature-polynomial labels separate the specified
states, retain all ordinary derivatives and have the prescribed
normalizations and local Ward identities. Each normalized finite
mixing block has an invertible limit. The exact identities and
terminal constraints exclude gauge-breaking relevant counterterms
and all stipulated excluded directions in the ultraviolet limit.
\end{theorem}

\begin{proof}
Equation~\eqref{eq:ch8-YM-asymptotic-freedom} gives the universal
leading term and \(g_N^2=O((N+1)^{-1})\). This proves the asserted
sufficiency of the power bound by comparison with
\(\sum_N (N+1)^{-p+\alpha_j-\alpha_i}\). The inverse-square estimate gives a
summable difference between \(g_N^2\) and
\((2b_0(G)\log L\,(N+1))^{-1}\). Thus the diagonal product
\(D_{i,N}=\prod_{k<N}z_{i,k}\), divided by \((N+1)^{\alpha_i}\),
has a nonzero limit by the logarithmic calculation in
Lemma~\ref{lem:ch8-renormalization-product}. Dividing row \(i\) by
\(D_{i,N}\) gives increments with coefficients
\(m_{ij,N}D_{j,N}/D_{i,N+1}\). The weighted sums give absolute
summability. Induction over the rows gives a triangular limit with
nonzero diagonal. Triangular inversion in each slot preserves and
reflects convergence and whether a fixed test detects any component.

Multilinearity and the vanishing of relation insertions give a unique
distribution family on the quotient. The chosen extensions agree with
the prescribed restrictions by uniqueness of limits. The first
derivative identities pass on the full space and iteration gives all
descendants. Taking limits in the tested relations preserves their
contact terms. By continuity the two response formulas converge on the same probe.
The margin therefore distinguishes the two limiting states. The action
coefficient is the quadratic coefficient of the Wilson plaquette
in \eqref{eq:wilson-action-ch2}, obtained by expanding the squared
displacement of a unitary basis under a plaquette with second-order
curvature limit. Its quantum calibration uses the separate insertion
estimate. The other specified normalization tests pass by uniqueness
of the scalar limits.

Finally the map \(v\mapsto((U(g)Ev-Ev)_g,Rv)\) is injective and
has finite-dimensional range in a Hausdorff product. Its inverse on
that range is continuous. The residual estimates therefore give
\(v_N\to0\) on every full test. Linearity and the range equality give
vanishing of the insertion for every excluded direction. The corrected and matched families
have the same limits, including derivatives. This ultraviolet statement
does not establish reconstruction or a spectral bound.
\end{proof}

\begin{remark}
Hypothesis~\ref{hyp:ch8-observable-convergence} contains substantial model-dependent content: construction of renormalized composite observables, control of contact terms, operator mixing, and nonvanishing of the limiting correlations.  The abstract recursion estimates determine their logarithmic scaling once those constructions are available, but do not create the continuum observables by themselves.
\end{remark}

The spectral decompositions of Appendix~\ref{ch:heat-expanded} enter the ultraviolet construction through the organization of fluctuation covariances into positive, local scale components.  Gauge-covariant heat kernels and finite-propagation approximants provide the locality estimates needed to define the polymer Banach spaces, while the equivariant geometry of Appendix~\ref{ch:equivariant-expanded} identifies the physical and gauge directions without placing a globally smooth gauge slice into the definition of the theory.  These are structural inputs to the exact RG map.  They do not determine \(\beta_0\), the finite-horizon coupled boundary solution, or the compatible tuned cutoff family without the dynamical estimates in Hypotheses~\ref{hyp:ch8-exact-uv-chart}, \ref{hyp:beta}, \ref{hyp:ch8-coupled-uniformity}, and~\ref{hyp:ch8-bare-transversality}.

The scalar ultraviolet recursion and the infinite-horizon stable-graph results are assertions about their stated abstract recursions.  The Yang-Mills application instead uses a finite coarse-graining horizon, cutoff irrelevant data, prescribed physical terminal relevant and marginal data, increasing weights, and a separately compatible tuned family.  The finite-volume coupling coordinate and its analytic properties, scalar scheme invariance, the scalar asymptotics, and the conditional finite-horizon contraction have the stated proofs.  Applying them to pure Yang-Mills still requires verification of the exact coordinate chart, the sector-dependent beta remainder, the uniform envelope estimates and cross-Lipschitz bounds, bare marginal and relevant transversality, horizon compatibility, the gauge identities and counterterm completeness, and local renormalized-observable convergence with its contact-term prescription.  Even after those ultraviolet obligations have been discharged, the physical mass gap requires an additional cutoff-uniform coercivity mechanism connecting the ultraviolet trajectory to the infrared.  If that gap is first established at a coarse matching scale, returning it to the original cutoff theory also requires Hypotheses~\ref{hyp:ch7-eliminated-sector-coercivity} and~\ref{hyp:ch7-YM-reverse-transfer-package}; asymptotic freedom supplies neither input.  No such mechanism is assumed or inferred in this section.

\section{The matching scale and the physical lower bound}
\label{ch:uvir}
\bookmark[level=1,dest=appendix.J]{Appendix J. The matching scale and the physical lower bound}
\begingroup
\hypertarget{support.letter4}{}
\topic{guide.14}{The mass estimate at the matching scale}
A dimensionful quantity can be constructed from the running coupling before any estimate on the energy of an excitation is available. We first compute that quantity. We then ask for a lower bound, in those units, on the energy of the state least visible to the matching observables.

\sresult{proposition.10.2}{Proposition S10.2 (physical units for a gap).}
Let $H$ represent a densely defined closed nonnegative form $\mathfrak t$ on a Hilbert space with simple normalized vacuum $\Omega$. Write $P_0=|\Omega\rangle\langle\Omega|$. For $m\geq0$ the following conditions are equivalent:
\begin{equation}
 \mathfrak t[f]\geq m\|(I-P_0)f\|^2,\qquad
 \operatorname{spec}(H)\subset\{0\}\cup[m,\infty),\qquad
 \|e^{-tH}(I-P_0)\|\leq e^{-mt}\quad(t\geq0).
\end{equation}
The form inequality holds on $\operatorname{Dom} H^{1/2}$. Integrating $\lambda$ or $e^{-2t\lambda}$ against the spectral measure proves both inequalities from the support statement. Conversely, any nonzero spectral projection on $(0,m-\epsilon]$ yields a unit vector whose squared norm after evolution is at least $e^{-2t(m-\epsilon)}$. Taking arbitrarily large $t$ gives the support condition. The best lower bound has units of inverse physical time.

\sresult{definition.10.3}{Definition S10.3 (reciprocal coupling).}
At spacing $a_n=a_{\rm phys}L^{-n}$, with $L>1$, the controlled positive reciprocal sequence has the form
\begin{equation}
 y_{n+1}=y_n+2\beta_0+c_{\rm rec}/y_n+r_n,\qquad
 |r_n|\leq C_R/y_n^2,\quad \beta_0>0.
\end{equation}
Here $n$ counts steps towards the cutoff. For horizons compatible exactly at common spacings, $y_n=u_{N-n,N}^{-2}$ for $N\ge n$. The inverse expansion of the scalar marginal coordinate gives $c_{\rm rec}=2\beta_1^{\rm cg}-3\beta_0^2$ and $\beta_0=b_0\log L$.

\sresult{lemma.10.4}{Lemma S10.4 (growth of the reciprocal coupling).}
Choose $Y_*$ so that $|c_{\rm rec}|/Y_*+C_R/Y_*^2\leq\beta_0$. For $y_0\geq Y_*$, each increment is between $\beta_0$ and $3\beta_0$. Indeed this holds at the first step, and the new value stays above $Y_*$. Summation gives $y_0+\beta_0n\leq y_n\leq y_0+3\beta_0n$.

\sresult{theorem.10.5}{Theorem S10.5 (dimensional transmutation).}
Set $c_L=(\log L)/(2\beta_0)$, $\theta=c_{\rm rec}\log L/(4\beta_0^2)$ and $\Lambda_n=a_n^{-1}e^{-c_Ly_n}y_n^{\theta}$. For the sequence just described, $\Lambda_n$ converges to a finite strictly positive $\Lambda_{\rm RG}$. Writing $d_n=y_{n+1}-y_n$, one has $\log(1+d_n/y_n)=2\beta_0/y_n+O(y_n^{-2})$. In the increment of $\log\Lambda_n$, the constant term $\log L-2\beta_0c_L$ and the coefficient $-c_Lc_{\rm rec}+2\beta_0\theta$ of $y_n^{-1}$ vanish. The remainder is absolutely summable by S10.4.

The same conclusion holds for $\Lambda_N^{\rm cut}=a_{{\rm cut},N}^{-1}\exp(-c_Lu_{0,N}^{-2})(u_{0,N}^{-2})^\theta$ on the horizons of \sref{theorem.9.33}{S9.33} with the prescribed weak target. In the summably defective case compare $u_{1,N+1}$ and $u_{0,N}$ at the same spacing. Their inverse squares differ by $O(d_N)$ by the common-scale estimate in \sref{hypothesis.9.31}{S9.31}. The derivative of $-c_L y+\theta\log y$ is bounded on the controlled range. Combining the common-scale comparison with the finest exact step on horizon $N+1$ gives

\begin{equation*}
 |\log\Lambda_{N+1}^{\rm cut}-\log\Lambda_N^{\rm cut}|
 \leq C\bigl(d_N+(N+1)^{-2}\bigr).\tag{\stagdest{equation.10.22}S10.22}\label{proof.folio:equation.10.22}
\end{equation*}
Summability again gives a finite real logarithm. Comparison of the numerical scales defined by different spatial-volume states requires the common physical normalization of \sref{hypothesis.10.33}{S10.33}.

\topic{guide.15}{Time-slice fluctuations and the energy of a cell}
\sresult{theorem.10.11}{Theorem S10.11 (the reflecting reference block).}
For the conditional coordinate law and reflecting form in \sref{hypothesis.10.10}{S10.10},
\begin{equation}
 \mathfrak l[f]\geq(\ell_{\rm geom}/\tau_k)\operatorname{Var}_\nu(f),
 \qquad \ell_{\rm geom}=\kappa_*\pi^2 e^{-M_*}/D_*^2 .
\end{equation}
The convex-domain Poincar\'e inequality for Lebesgue measure has constant $D_*^2/\pi^2$. In the infimum over constants defining the variance, replacing Lebesgue measure by $\nu$ costs at most the ratio of the maximum and minimum densities, bounded by $e^{M_*}$. The closed form defines a nonnegative generator $L$ with $L1=0$. The Markov semigroup $R=e^{-\tau_k L}$ preserves constants, and spectral calculus gives on $L^2(\nu)$
\begin{equation}
 (1-e^{-\ell_{\rm geom}})\operatorname{Var}_\nu(f)
 \leq\langle f,(I-R)f\rangle\leq\|f\|^2 .
\end{equation}
The lower bound for the unbounded form passes to any physical generator form which dominates it on the same centered space. The bounded estimate compares transitions on the indicated law.

\sresult{theorem.10.14}{Theorem S10.14 (gluing a finite partition).}
Let $p_i>0$ be the masses of the cells of a finite partition, $\mu_i$ their normalized conditional laws and $\bar f_i=\int f\,d\mu_i$. For a nonnegative form $E$, let $E_i$ and $E_c$ control the cell variances and the variance of $\bar f$ with constants $\lambda_i,\lambda_c>0$. Write $W=\sum_i p_i\operatorname{Var}_{\mu_i}f$, $C=\operatorname{Var}_{p}\bar f$ and $\lambda_*=\min\{\lambda_c,\min_i\lambda_i\}$. If the comparison on the common form domain is
\begin{equation}
 \sum_i p_i E_i(f)+E_c(\bar f)\le A E(f)+\delta_{\rm gl} W,
 \qquad A>0,\quad 0\le\delta_{\rm gl}<\lambda_*,
\end{equation}
then $E(f)\geq(\lambda_*-\delta_{\rm gl})\operatorname{Var}_\mu(f)/A$. In fact the centered function splits orthogonally into its fluctuation about the cell mean and the centered cell mean. Thus $W+C=\operatorname{Var}_\mu f$, and the left side of the comparison is at least $\lambda_*(W+C)$.

\sresult{theorem.10.17}{Theorem S10.17 (conductance and the coarse form).}
Let $K$ be reversible for $\mu$ and write $J(dx,dy)=\mu(dx)K(x,dy)$ for its edge law. The conductance $\Phi$ is the infimum of $J(A,A^c)/\mu(A)$ for $0<\mu(A)\leq1/2$. Then the dimensionless form $E_K(f)=\frac12\int|f(x)-f(y)|^2dJ$ satisfies $E_K(f)\geq\Phi^2\operatorname{Var}_\mu(f)/2$. To see the constant, take bounded $g\geq0$ with support of mass at most one half. With $A_t=\{g>t\}$, integration over the two orientations of each edge gives
\begin{equation}
 2\Phi\|g\|_2^2
 \leq 4\int_0^\infty tJ(A_t,A_t^c)\,dt
 =\int|g(x)^2-g(y)^2|\,dJ
 \leq 2\sqrt{2E_K(g)}\|g\|_2 .
\end{equation}
The last step uses Cauchy-Schwarz and the two equal marginals. Apply this inequality to the positive and negative parts of $f$ about a median. The sum of their edge energies is at most $E_K(f)$, and the squared distance from a median is at least the variance. Truncation gives the result on $L^2$ for real $f$. Real and imaginary parts give it for complex $f$.

\sresult{corollary.10.19}{Corollary S10.19 (the slice bound).}
Use the actual one-slice compression $P_b$ and the full-cell kernels specified in \sref{hypothesis.10.18}{S10.18}. The coarse and local contributions to the form are bounded below by $\operatorname{Cond}_*^2 C/(2\tau_k)$ and $\ell_{\rm cell}W/\tau_k$. S10.14 therefore gives $E(f)\geq\lambda_{\rm dec,k}\operatorname{Var}_\mu f$, where $\lambda_{\rm dec,k}=q_* /(A_*\tau_k)$. Since $P_b$ is a positive injective contraction on a nonzero centered slice space, every unit vector in that space has strictly positive $P_b$ expectation. Its centered transfer-form infimum is strictly smaller than $1/\tau_k$. Writing $m_{\rm cond,k}$ for the lower spectral edge of $-\tau_k^{-1}\log P_b$ on that space gives

\begin{equation*}
 0<\tau_k\lambda_{\rm dec,k}<1,\qquad
 m_{\rm cond,k}\geq-\tau_k^{-1}\log(1-\tau_k\lambda_{\rm dec,k})
 \geq\lambda_{\rm dec,k}.\tag{\stagdest{equation.10.80}S10.80}\label{proof.folio:equation.10.80}
\end{equation*}
At $K=k_*(a)$, the matching window gives

\begin{equation*}
 m_{\rm cond,K}\geq\lambda_{\rm dec,K}\geq
 \widehat m_{\rm cond}\Lambda_{\rm RG},\qquad
 \widehat m_{\rm cond}=q_* /(A_*c_\tau^+) .\tag{\stagdest{equation.10.81}S10.81}\label{proof.folio:equation.10.81}
\end{equation*}
This is a statement about a single slice. A full physical state orthogonal to all such insertions enters only through the complementary estimate of S10.33.

\topic{guide.16}{Localization and the complementary Hamiltonian}
\hypertarget{proof.rev.topic.8.1}{}\sresult{theorem.10.20}{Theorem S10.20 (localization of a gradient form).}
For the closed gradient form $\mathcal E[f]=\int_M |\nabla f|^2\,d\mu$ on a smooth Riemannian manifold with positive smooth density, take a finite real smooth partition $\sum_i\chi_i^2=1$ whose multipliers preserve the form domain. In the weighted Sobolev realization it suffices to have bounded localizers and $\|\sum_i|\nabla\chi_i|^2\|_\infty<\infty$. Imposed boundary conditions must also be preserved. The form identity is

\begin{equation*}
 \sum_i\mathcal E[\chi_i f]=\mathcal E[f]
 +\int_M|f|^2\sum_i|\nabla\chi_i|^2\,d\mu .\tag{\stagdest{equation.10.84}S10.84}\label{proof.folio:equation.10.84}
\end{equation*}
Indeed $f\nabla\chi_i=\nabla(\chi_i f)-\chi_i\nabla f$ is square integrable on this domain. The cross terms in the expansion of the gradient square cancel because $\sum_i\chi_i\nabla\chi_i=0$.

\sresult{theorem.10.21}{Theorem S10.21 (localization of a jump form).}
For $\mathcal E_K=E_K$ as in S10.17 and a finite real partition $\sum_i\chi_i^2=1$, expanding the square at the two ends of an edge gives

\begin{equation*}
 \sum_i\mathcal E_K[\chi_i f]=\mathcal E_K[f]
 +\frac12\int\operatorname{Re}(\overline{f(x)}f(y))
       \sum_i (\chi_i(x)-\chi_i(y))^2\,J(dx,dy).\tag{\stagdest{equation.10.87}S10.87}\label{proof.folio:equation.10.87}
\end{equation*}
Symmetry and $2|f(x)f(y)|\leq |f(x)|^2+|f(y)|^2$ bound the absolute error by $\frac12\int |f|^2 b_\chi\,d\mu$, where
\begin{equation}
 b_\chi(x)=\int\sum_i(\chi_i(x)-\chi_i(y))^2 K(x,dy).
\end{equation}

\sresult{theorem.10.22}{Theorem S10.22 (localization of vacuum-orthogonal vectors).}
Let $E$ be a closed nonnegative form on a Hilbert space with normalized vacuum $\Omega$. Suppose the bounded localizers preserve the form domain and satisfy

\begin{equation*}
 \sum_\alpha\|\chi_\alpha f\|^2=\|f\|^2 .\tag{\stagdest{equation.10.92}S10.92}\label{proof.folio:equation.10.92}
\end{equation*}
Suppose $E[\chi_\alpha f]\geq\lambda_{\rm loc}(\|\chi_\alpha f\|^2-|\ell_\alpha(f)|^2)$ and $\sum_\alpha |\ell_\alpha(f)|^2\leq C_c E[f]$ for $f\perp\Omega$, where the $\ell_\alpha$ are form-domain linear functionals and $\lambda_{\rm loc}>0$, $C_c\geq0$. A localization remainder $0\leq r_{\rm IMS}<\lambda_{\rm loc}$ with

\begin{equation*}
 E[f]\geq \sum_\alpha E[\chi_\alpha f]-r_{\rm IMS}\|f\|^2\tag{\stagdest{equation.10.95}S10.95}\label{proof.folio:equation.10.95}
\end{equation*}
gives $E[f]\geq[(\lambda_{\rm loc}-r_{\rm IMS})/(1+\lambda_{\rm loc}C_c)]\|f\|^2$ on the vacuum complement. To prove it, sum the local inequality, use (S10.92) for the squared norms and use the bound on the sum of the squared functionals. Inserting the result in (S10.95) leaves $(1+\lambda_{\rm loc}C_c)E[f]$ on the left.

For the block realization in \sref{hypothesis.10.27}{S10.27}, put $R_D(z)=(D-z)^{-1}$ for $z\in\rho(D)$ and $F_P(z)=A-z-BR_D(z)B^*$. On $\operatorname{Dom} A\oplus\operatorname{Dom}D$ one has

\begin{equation*}
 H-z=
 \begin{pmatrix}I&BR_D(z)\\0&I\end{pmatrix}
 \begin{pmatrix}F_P(z)&0\\0&D-z\end{pmatrix}
 \begin{pmatrix}I&0\\R_D(z)B^*&I\end{pmatrix}.\tag{\stagdest{equation.10.108}S10.108}\label{proof.folio:equation.10.108}
\end{equation*}
Multiplication gives the identity. The outer factors are boundedly invertible, and the right factor preserves the product domain since $R_D(z)$ maps into $\operatorname{Dom}D$. The invertibility test for $H-z$ reduces to that for $F_P(z)$.

\sresult{remark.10.28}{Remark S10.28 (the two complements).}
On the operator domain the off-diagonal block satisfies
\begin{equation}
 B=\Pi_P H\Pi_Q=-\Pi_P[H,\Pi_P]\Pi_Q.
\end{equation} A low sector invariant under the self-adjoint transfer operator reduces the Hamiltonian, and $B=0$. In the general case $B^*\Omega=0$ still follows from $H(\Omega,0)=0$. The high sector $\Pi_Q$ at matching and the discarded sectors of earlier exact blocking maps are defined by different projections. Their estimates are needed at different stages.

\sresult{corollary.10.29}{Corollary S10.29 (the full gap at matching).}
Under \sref{hypothesis.10.23}{S10.23}, S10.22 gives the low-sector bound with $\widehat\alpha=(\widehat\lambda-\widehat r)/(1+\widehat\lambda\widehat C)$. Indeed $(\lambda-r)/(1+\lambda C)$ is increasing in $\lambda$ and decreasing in $r,C$ for $\lambda>r\geq0$. For $(p,q)\perp(\Omega,0)$ the restrictions to both sectors and the bound on $B$ from S10.27 give the scalar lower estimate
\begin{equation}
 \langle(p,q),H(p,q)\rangle\geq\Lambda_{\rm RG}
 (\widehat\alpha\|p\|^2+\widehat\gamma\|q\|^2
 -2\widehat\varepsilon\|p\|\|q\|).
\end{equation}
Its smaller eigenvalue, in units of $\Lambda_{\rm RG}$, is
$\widehat m_{\rm block}=(\widehat\alpha+\widehat\gamma-
\sqrt{(\widehat\alpha-\widehat\gamma)^2+4\widehat\varepsilon^2})/2$.
The determinant condition in S10.27 makes this positive. Closure gives the bound on the form domain.

\topic{guide.17}{Reverse transport and the remaining comparisons}
\sresult{lemma.10.30}{Lemma S10.30 (losses in a one-directional comparison).}
Let $m_0>0$, $0\leq\alpha_j<1$, $\beta_j\geq0$. If

\begin{equation*}
 m_{j+1}\geq (1-\alpha_j)m_j-\beta_j ,\tag{\stagdest{equation.10.125}S10.125}\label{proof.folio:equation.10.125}
\end{equation*}
then induction gives
\begin{equation}
 m_n\geq m_0\prod_{\ell=0}^{n-1}(1-\alpha_\ell)
 -\sum_{j=0}^{n-1}\beta_j\prod_{\ell=j+1}^{n-1}(1-\alpha_\ell).
\end{equation}
When $0\leq\alpha_j\leq1/2$, the initial product is at least $\exp(-2\sum_j\alpha_j)$. Each product multiplying a loss is at most one. A uniform positive lower bound follows when the resulting first term exceeds the sum of the additive losses by a fixed margin.

\sresult{definition.10.31}{Definition S10.31 (a common ambient space).}
Embed the cutoff and limiting spaces as closed subspaces of a Hilbert space $\mathcal K$. Extend each closed nonnegative form by $+\infty$ off its domain. Mosco convergence imposes the lower bound $\mathfrak t[u]\leq\liminf_n\mathfrak t_n[u_n]$ along weakly convergent $u_n\rightharpoonup u$ in $\mathcal K$. For each $u$ in the limit space there must also be a strongly converging sequence from the cutoff spaces with $\limsup_n\mathfrak t_n[u_n]\leq\mathfrak t[u]$. Vacuum compatibility means that chosen normalized zero-energy vectors $\Omega_n$ converge strongly to a normalized zero-energy $\Omega$.

\sresult{lemma.10.32}{Lemma S10.32 (uniform coercivity in the spatial limit).}
In the setting of S10.31 suppose $\mathfrak t_n[u_n]\geq m\|u_n-\langle\Omega_n,u_n\rangle\Omega_n\|^2$ with the same $m>0$ for every $n$. For a finite-energy vector $u$ choose a strongly recovering sequence. Its projection on $\Omega_n$ converges strongly to that of $u$ on $\Omega$. Applying the cutoff inequality to the recovering sequence and using its energy upper bound gives $\mathfrak t[u]\geq m\|u-\langle\Omega,u\rangle\Omega\|^2$. This proof allows an infinite-volume positive spectrum with a continuous lower edge.

\sresult{theorem.10.35}{Theorem S10.35 (the full cutoff Hamiltonian).}
On the exact all-scale family of \sref{theorem.8.38}{S8.38} and \sref{theorem.9.33}{S9.33}, suppose \sref{hypothesis.10.33}{S10.33} holds. There is a cutoff-independent $\bar a>0$ such that for every admissible $a=a_{{\rm cut},N}\leq\bar a$ and spatial volume $V$,
\begin{equation}
 \mathfrak t_{a,V}[F]\geq c_*\Lambda_{\rm RG}\|(I-P_{a,V})F\|^2,
 \qquad c_*=\rho_{\rm final}>0 .
\end{equation}
Here $P_{a,V}$ projects onto the stationary vacuum. On the slice branch set $D_\tau=(I-T_K^b)/\tau$, $A=\lambda_{\rm dec,K}$, and $h_\tau(m)=(1-e^{-\tau m})/\tau$. By S10.19 the compression of $D_\tau$ to the centered slice has lower bound $A$. In the complement take the lower bound $\gamma$ and write $c$ for the off-diagonal norm. The three scalar inequalities of S10.33 make $\left(\begin{smallmatrix}A-h_\tau(m)&-c\\-c&\gamma-h_\tau(m)\end{smallmatrix}\right)$ positive semidefinite. Thus $D_\tau\geq h_\tau(m)$ on the full centered space. Spectral mapping gives $H_K\geq m$ there. When the slice exhausts the physical space only the retained lower bound enters. On the localization branch S10.29 gives the terminal estimate directly.

Let $\mu=\widehat m_{\rm term}\Lambda_{\rm RG}$ be the calibrated terminal value. At each exact step \sref{proposition.7.25}{S7.25} splits the fine space into reducing summands for the physical Hamiltonian. A bound $g_{k+1}=h_{a_{k+1}}(\mu)$ on the retained time-step form transports with no error. On a nonzero complement the independent estimate $\gamma_k\geq g_{k+1}$ is for the form at the same duration $a_{k+1}$, so spectral calculus gives energy at least $\mu$ there too. On an onto step the Hamiltonians are unitarily equivalent. It follows by induction that $g_k=h_{a_k}(\mu)$ is a certified lower bound in the one-step form. The two defects in the reverse recurrence vanish on the exact chain. The weighted residual stipulated in S10.33 and \sref{corollary.7.30}{S7.30} give $g_0\geq\widehat\rho_{\rm rev}\Lambda_{\rm RG}$. Since $H_0\geq (I-e^{-a_0H_0})/a_0$, this is also a lower bound for the fine Hamiltonian on its vacuum complement. Applying S10.30 to any subsequent auxiliary comparisons gives $c_*$ as stated. S10.2 yields $\|e^{-tH_{a,V}}(I-P_{a,V})\|\leq e^{-c_*\Lambda_{\rm RG}t}$. At fixed $a$, S10.32 gives the same bound after passage to infinite spatial volume whenever the required vacuum-compatible form convergence has been established.

\topic{guide.30}{Estimates at the physical matching scale}
\hypertarget{proof.rev.topic.7.1}{}\sresult{hypothesis.10.10}{Hypothesis S10.10 (geometry of a controlled block).}
Construct the controlled patches from local gauge-invariant data. Remove the gauge and stabilizer directions exactly and condition on the exterior variables. Each resulting coordinate block $O$ is convex, of uniformly bounded dimension and physical support, with diameter at most $D_*$. Its conditional law is $d\nu=Z^{-1}e^{-U}dx$ with $\operatorname{osc}_O U\leq M_*$, including the chart and orbit Jacobians and the local counterterms. For the physical duration $\tau_k$ take the conservative reflecting form
\begin{equation}
 \mathfrak l[f]=\frac{\kappa_*}{\tau_k}\int_O|\nabla f|^2\,d\nu,
 \qquad \operatorname{Dom}\mathfrak l=H^1(O,\nu).
\end{equation}
The constants $D_*,M_*$ and $\kappa_*>0$ are independent of cutoff, volume, matching scale and patch. The bounded oscillation makes the weighted and ordinary Sobolev norms equivalent and gives a closed symmetric Markov form. A locally finite cover suffices for the coordinate construction. The partition used to glue variances at a finite spatial volume must itself be finite.

\sresult{hypothesis.10.18}{Hypothesis S10.18 (escape and relaxation of a whole cell).}
Use the stationary gauge-orbit law $\mu_k$ of one physical time slice and the isometry $J_1$ of \sref{lemma.7.31}{S7.31}. The centered slice space is nonzero and the physical transfer $T_k$ is positive and injective. Fix a single integer $b\geq1$ and put $\tau_k=ba_k$. The actual kernel $P_b=J_1^*T_k^bJ_1$ is conditional evolution of the slice over this duration. Its symmetric edge law is $M_k(dx,dy)=\mu_k(dx)P_b(x,dy)$. The form to be estimated is

\begin{equation*}
 E_k^{\rm step}(f)=\frac{\langle f,(I-P_b)f\rangle}{\tau_k}
 =\frac{\langle J_1 f,(I-T_k^b)J_1 f\rangle}{\tau_k}.
 \tag{\stagdest{equation.10.62}S10.62}\label{proof.folio:equation.10.62}
\end{equation*}
No semigroup law in $b$ is needed for these compressions. At every finite spatial volume construct a finite partition of the orbit space into positive-mass cells $X_i$, including the full large-field region. Let $p_i=\mu_k(X_i)$, $\mu_i=\mu_k(\cdot\mid X_i)$, and $\bar f_i=\int f\,d\mu_i$. The reversible coarse kernel is $K(i,j)=M_k(X_i,X_j)/p_i$ with form $E_c(g)=\langle g,(I-K)g\rangle_p/\tau_k$. Its conductance must be at least a uniform $\operatorname{Cond}_*>0$, including on unions of cells of arbitrarily small positive mass at most one half.

Choose a reversible Markov contraction $K_i$ on each full $L^2(\mu_i)$ and put $E_i(f)=\langle f,(I-K_i)f\rangle/\tau_k$. For each controlled cell establish on this space

\begin{equation*}
 \operatorname{Var}_{\mu_i}(f)\leq\lambda_{i,k}^{-1}E_i(f),
 \qquad \tau_k\lambda_{i,k}\geq\ell_{\rm ctrl},\qquad
 \ell_{\rm ctrl}=\eta_*(1-e^{-\ell_{\rm geom}})>0,\quad 0<\eta_*\leq1 .
 \tag{\stagdest{equation.10.71}S10.71}\label{proof.folio:equation.10.71}
\end{equation*}
Where the complete cell measure and centered variance are identified with the coordinate block of S10.10, transport $R_i=e^{-\tau_kL_i}$ to this same space. The independent comparison $I-K_i\geq\eta_*(I-R_i)$ there and S10.11 imply (S10.71). A conditional coordinate estimate alone covers the mean conditional variance. The variance of the conditional mean is still present, so (S10.71) has to be proved independently whenever this identification and comparison are unavailable. Each large-field cell must also satisfy $\tau_k E_i(f)\geq\ell_{\rm LF,*}\operatorname{Var}_{\mu_i}(f)$ on the full cell space, with $\ell_{\rm LF,*}>0$. The cell constant is

\begin{equation*}
 \ell_{\rm cell}=\min\{\ell_{\rm ctrl},\ell_{\rm LF,*}\}>0 .
 \tag{\stagdest{equation.10.73}S10.73}\label{proof.folio:equation.10.73}
\end{equation*}

The remaining estimate on the slice compares the chosen kernels to physical evolution. For $W=\sum_i p_i\operatorname{Var}_{\mu_i}(f)$ require, for all $f\in L^2(\mu_k)$,
\begin{equation}
 \sum_i p_iE_i(f|_{X_i})+E_c(\bar f)
 \leq A_*E_k^{\rm step}(f)+\frac{\delta_{\rm gl,*}}{\tau_k}W,\qquad
 q_*=\min\{\ell_{\rm cell},\operatorname{Cond}_*^2/2\}-\delta_{\rm gl,*}>0.
\end{equation}
The constants $A_*>0,\delta_{\rm gl,*}\geq0$, the positive margin, and the preceding lower bounds are uniform in cutoff, volume, matching scale, cell, exterior and boundary data, orbit stratum and large-field history. Every form uses the same duration and actual stationary law. An auxiliary mass or horizon regulator suppressing some of the transitions would change the quantity to be estimated.

\sresult{hypothesis.10.23}{Hypothesis S10.23 (localization on the low sector).}
For the alternative matching argument give an intrinsic gauge-invariant orthogonal decomposition $\mathcal H=\mathcal H_P\oplus\mathcal H_Q$, $\Omega\in\mathcal H_P$, constructed from gauge-covariant positive spectral decompositions. The restriction $E_P$ of the physical form to $\operatorname{Dom}E\cap\mathcal H_P$ is closed and densely defined in $\mathcal H_P$, with $E_P[\Omega]=0$. Construct bounded localizers from local gauge-invariant curvature data preserving this domain, together with local vacuum functionals $\ell_\alpha$. Verify the three form bounds of \sref{theorem.10.22}{S10.22} and its partition identity on $\mathcal H_P$. The form commutators must be controlled by the exact renormalization locality norms. Uniformly in cutoff, volume and depth the constants must satisfy

\begin{equation*}
 \lambda_{\rm loc}\geq\widehat\lambda\Lambda_{\rm RG},\qquad
 r_{\rm IMS}\leq\widehat r\Lambda_{\rm RG},\qquad
 C_c\leq\widehat C\Lambda_{\rm RG}^{-1},\qquad
 \widehat\lambda>\widehat r\geq0,\quad \widehat C<\infty .
 \tag{\stagdest{equation.10.102}S10.102}\label{proof.folio:equation.10.102}
\end{equation*}
If the reference forms in S10.10 concern the same measures and same centered spaces and the unbounded physical localized forms dominate them, a sufficient choice allowed by S10.11 is

\begin{equation*}
 \widehat r<\widehat\lambda\leq
 \frac{\kappa_*\pi^2e^{-M_*}}{c_\tau^+D_*^2}.\tag{\stagdest{equation.10.103}S10.103}\label{proof.folio:equation.10.103}
\end{equation*}
This requires its right-hand side to exceed $\widehat r$ and the selected value to satisfy all later comparisons. In the absence of the form identification, the low-sector coercivity assumption is independent.

\sresult{hypothesis.10.27}{Hypothesis S10.27 (separation and mixing of the Hamiltonian sectors).}
Realize the physical Hamiltonian as $H=\left(\begin{smallmatrix}A&B\\B^*&D\end{smallmatrix}\right)$ on $\operatorname{Dom}A\oplus\operatorname{Dom}D$, where $A$ is associated with the low-sector closed form, $D$ is self-adjoint and $B:\mathcal H_Q\to\mathcal H_P$ is bounded. With $\widehat\alpha=(\widehat\lambda-\widehat r)/(1+\widehat\lambda\widehat C)$, require
\begin{equation}
 D\geq\widehat\gamma\Lambda_{\rm RG} I,\qquad B^*\Omega=0,\qquad
 \|B\|\leq\widehat\varepsilon\Lambda_{\rm RG},\qquad
 \widehat\gamma>0,\quad \widehat\varepsilon^2<\widehat\alpha\widehat\gamma .
\end{equation}
The constants are uniform along the selected family in cutoff, volume and depth. S10.22 derives $\widehat\alpha$ from S10.23.

\sresult{hypothesis.10.33}{Hypothesis S10.33 (matching the Wilson trajectory).}
For all sufficiently small admissible spacings $a=L^{-N}a_{\rm phys}$, extend the compatible family of S9.33 to $K=k_*(a)$ inside the exact all-scale domain. The weak target must satisfy S10.5 and the exact or summably defective horizon alternative of S9.31. The selected stationary states have a common physical normalization of $\Lambda_{\rm RG}$. Set $\tau=ba_K$, using the fixed slice integer on the conductance branch and $b=1$ on the localization branch, and require $0<c_\tau^-\leq\tau\Lambda_{\rm RG}\leq c_\tau^+<\infty$ uniformly.

Choose one complete terminal estimate. For the time-slice choice impose S10.10 and S10.18 and let $A=\lambda_{\rm dec,K}$, $m=\widehat m_{\rm cond}\Lambda_{\rm RG}$. Write $\Pi_c=J_1J_1^*$, $\Pi_e=I-\Pi_c$, $D_\tau=(I-T_K^b)/\tau$ and $h_s(m)=(1-e^{-sm})/s$. If $\Pi_e\ne0$, establish $D_\tau|_{\Pi_e}$ in the sense of compressed forms bounded below by $\gamma I$. Set $c=\|\Pi_cT_K^b\Pi_e\|/\tau$ and verify
\begin{equation}
 A\geq h_\tau(m),\qquad \gamma\geq h_\tau(m),\qquad
 c^2\leq(A-h_\tau(m))(\gamma-h_\tau(m)).
\end{equation}
If $\Pi_e=0$ only the first inequality is needed. The omitted-sector estimate here concerns the bounded transfer form, even when the slice does not reduce the Hamiltonian. For the alternative terminal estimate impose S10.23 and S10.27, with the mass $\widehat m_{\rm block}\Lambda_{\rm RG}$ of S10.29.

Use the selected dimensionless value $\widehat m_{\rm term}$ in every comparison below. Put $\mu=\widehat m_{\rm term}\Lambda_{\rm RG}$, $g_K=h_{a_K}(\mu)$ and
\begin{equation}
 \widehat g_{\rm match}
 =\min_{x\in[c_\tau^-/b,c_\tau^+/b]}
 \frac{1-e^{-\widehat m_{\rm term}x}}{x}>0 .
\end{equation}
When the set $I_e$ of earlier exact steps with nonzero complement is nonempty, require $(c_\tau^+/b)\widehat m_{\rm term}\leq1-\xi$ with cutoff-independent $0<\xi<1$. This ensures $a_K\mu\leq1-\xi$ for compatibility of the transfer-form bounds. The independent estimate on each of those complements remains to be proved. Impose \sref{hypothesis.8.33}{S8.33} and \sref{hypothesis.8.34}{S8.34} on the actual exact pullbacks with $a_{k+1}=b_ka_k$, with the same $g_K$ and a strictly positive residual
\begin{equation}
 \left(\prod_{k=0}^{K-1} r_k\right)\widehat g_{\rm match}
 -\sum_{j=0}^{K-1}\frac{\beta_j^{\rm rev}}{\Lambda_{\rm RG}}
             \prod_{k=0}^{j}r_k\geq\widehat\rho_{\rm rev}>0 .
\end{equation}
This is \sref{equation.8.122}{(S8.122)} with $g_{\rm term}=\widehat g_{\rm match}\Lambda_{\rm RG}$. Whenever auxiliary, vacuum-compatible Hamiltonian-form comparisons follow this chain, impose (S10.125) in their forward direction, with $0\leq\alpha_j^{\rm aux}\leq1/2$ and $\beta_j^{\rm aux}\geq0$. Set $A_{\rm aux}=\sum_j\alpha_j^{\rm aux}$ and $B_{\rm aux}=\Lambda_{\rm RG}^{-1}\sum_j\beta_j^{\rm aux}$ and require
\begin{equation}
 \rho_{\rm final}=\inf_{a,V}
 \bigl[\widehat\rho_{\rm rev}e^{-2A_{\rm aux}(a,V)}
             -B_{\rm aux}(a,V)\bigr]>0 .
\end{equation}
An empty auxiliary chain has both sums zero. Reverse defects enter only the preceding residual. All comparisons refer to the same unmodified physical Wilson family, include the full large-field sector and are uniform in cutoff and spatial volume, depth, boundary data, orbit strata and large-field histories.

\topic{proof.detail.lattice.cells}{From a conditional Neumann form to a physical cell transition}
At the matching scale, write $\tau_k=ba_k$ for the time separation of the two Wilson slices and let $\mu_i$ be the normalized stationary law on a cell of the time-zero partition.

The local estimate depends on which probability measure carries the variance. On a controlled coordinate block $O$ let $\nu$ be the law conditional on its exterior, after removing gauge and stabilizer directions. Write $\nu(dx)=Z^{-1}e^{-U(x)}dx$. Suppose $O$ is convex, its diameter is at most $D_*$, and $\sup_O U-\inf_O U\leq M_*$. For comparison, take the conservative Neumann form
\begin{equation}
 {\mathfrak l}(f,f)=\frac{\kappa_*}{\tau_k}\int_O |\nabla f|^2\,d\nu,
 \qquad f\in H^1(O,\nu),
\end{equation}
where $\kappa_*>0$. The diameter and density bounds, as well as $\kappa_*$, must hold independently of the cutoff, the spatial volume, the matching scale and the patch. The density includes the factors arising from the gauge-orbit measure.

For normalized Lebesgue measure on $O$, the Poincaré constant is at most $D_*^2/\pi^2$ \cite{r74,r75}. To compare the variances, write each as the infimum over constants $c$ of the integral of $|f-c|^2$. The ratio of the maximum to the minimum of the density relative to Lebesgue measure is at most $e^{M_*}$. Using the upper density bound for the variance and the lower one for the energy therefore gives
\begin{equation}
 {\mathfrak l}(f,f)\geq
 \frac{\ell_{\rm geom}}{\tau_k}\operatorname{Var}_{\nu}(f),
 \qquad
 \ell_{\rm geom}=\frac{\kappa_*\pi^2 e^{-M_*}}{D_*^2}.
\end{equation}
If $L_O$ is the nonnegative generator of the form, its spectrum on the orthogonal complement of constants starts at or above $\ell_{\rm geom}/\tau_k$. Consequently the reversible transition $R=\exp(-\tau_k L_O)$ satisfies
\begin{equation}
 \langle f,(I-R)f\rangle_\nu
 \geq (1-e^{-\ell_{\rm geom}})\operatorname{Var}_\nu(f)
 \qquad (f\in L^2(\nu)).
\end{equation}
Both $I-R$ and the physical one-step form are bounded on $L^2$. This permits a comparison at every frequency. By contrast, if the reference generator has eigenvalues tending to infinity, no bounded transfer form can dominate a fixed positive multiple of its gradient form, even up to a bounded norm error. Theorems~\sref{theorem.4.33}{S4.33} and \sref{theorem.4.34}{S4.34} give the finite-band and heat-semigroup versions of this comparison.

To use this inequality on a cell $X_i$, one must identify its full probability law $\mu_i$ and its centered variance with those of the reference block, or prove the corresponding full-cell inequality directly. In the first case, transport $R$ to $L^2(\mu_i)$ and write $K_i^{\rm loc}$ for the reversible cell kernel. An independent comparison on all of $L^2(\mu_i)$ of the form
\begin{equation}
 \langle f,(I-K_i^{\rm loc})f\rangle_{\mu_i}
 \geq\eta_*\langle f,(I-R)f\rangle_{\mu_i},
 \qquad 0<\eta_*\leq1 ,
\end{equation}
gives the dimensionless lower bound $\ell_{\rm ctrl}=\eta_*(1-e^{-\ell_{\rm geom}})$. If the reference law describes only the interior at fixed exterior, integration controls the mean conditional variance. The variance of the conditional mean is an additional term in the full-cell variance. For functions of the exterior alone all of the variance can lie in this second term. Accordingly Hypothesis~\sref{hypothesis.10.18}{S10.18} asks for a full-cell bound on the chosen kernels. The large-field cells must satisfy their own bound, and comparison with the physical transition still requires the comparison of the sum of all cell energies with the physical transition in \eqref{eq:main:4:5}.
\endgroup
\Dtopic{full.10}{Scale setting and infrared coercivity}
The passage from an asymptotically free ultraviolet trajectory to a positive infrared mass is the decisive nonperturbative step in four-dimensional Yang-Mills theory.  The ultraviolet recursion determines a dynamically generated physical scale. A spectral estimate for the Wilson Hamiltonian is a separate input in the argument below. Corollary~\ref{cor:ch8-not-mass-gap} separates the two issues in the normalized coordinate problem.  Conversely, a finite-cutoff strong-coupling gap does not identify the continuum trajectory on which the bare coupling tends to zero.  A complete argument must connect these regimes by estimates that remain uniform in the spatial volume, in the ultraviolet cutoff, and in the number of renormalization steps.  The constructive renormalization programme of Ba\l aban provides the natural small-field architecture for such a connection \cite{r15,r27,r16}, while asymptotic freedom supplies the expected ultraviolet scaling law \cite{r3,r4}.  The missing ingredient is a cutoff-uniform coercivity mechanism on the physical, gauge-invariant sector.

The purpose of this section is to formulate that mechanism in a form that separates general spectral analysis from the genuinely Yang-Mills-specific estimates.  The general part is proved completely.  It consists of a dimensional-transmutation lemma for controlled marginal recursions, local Poincar\'e inequalities obtained from transverse convexity and bounded perturbations, decomposition and conductance estimates for reversible forms, exact IMS localization identities, and a quantitative Feshbach-Schur reduction.  These ingredients are then assembled into an abstract mass-generation theorem with explicit constants.  The application to four-dimensional Yang-Mills is stated as a conditional theorem whose hypotheses identify, with full quantifiers, the model-dependent estimates that an exact all-scale renormalization analysis must establish.  This distinction is essential: spectral geometry converts verified geometric and probabilistic data into a lower spectral edge, but it cannot replace the dynamical argument that produces those data.

Let $(X,\mathcal F,\mu)$ be a probability space, let $\mathcal H=L^2(X,\mu)$, and let $\mathbf 1$ denote the constant unit vector.  A densely defined, closed, nonnegative symmetric form on $\mathcal H$ will be denoted by $\mathfrak t$.  Its domain is $\operatorname{Dom}(\mathfrak t)$ and its associated nonnegative self-adjoint operator is denoted by $H$.  Throughout the section the vacuum is assumed to be simple whenever a spectral gap is discussed, so that
\begin{equation}
 \ker H=\mathbb C\mathbf 1.
 \label{eq:ch9-simple-vacuum}
\end{equation}
The orthogonal projection onto the vacuum is $P_0=|\mathbf 1\rangle\langle\mathbf 1|$ and $P_0^\perp=I-P_0$.

\Dtopic{technical.29}{Physical energy and the transmuted scale}
\begin{definition}[Physical coercivity constant]
\label{def:ch9-physical-coercivity}
The physical coercivity constant of $\mathfrak t$ is
\begin{equation}
 \mathfrak m(\mathfrak t)
 =\inf\left\{
 \frac{\mathfrak t(f,f)}{\|f\|_2^2}:
 f\in\operatorname{Dom}(\mathfrak t),\ f\perp\mathbf 1,\ f\ne0
 \right\}.
 \label{eq:ch9-physical-coercivity}
\end{equation}
When $\mathfrak t$ is the Hamiltonian form of a cutoff theory, $\mathfrak m(\mathfrak t)$ has the dimensions of energy.  It must not be confused with the dimensionless gap of a one-step transfer operator.
\end{definition}

\begin{proposition}[Equivalent forms of physical coercivity]
\label{prop:ch9-gap-equivalences}
Assume \eqref{eq:ch9-simple-vacuum}.  For a number $m\ge0$, the following statements are equivalent:
\begin{equation}
 \mathfrak t(f,f)\ge m\|P_0^\perp f\|_2^2
 \qquad
 \text{for every }f\in\operatorname{Dom}(\mathfrak t),
 \label{eq:ch9-form-gap}
\end{equation}
\begin{equation}
 H\ge mP_0^\perp
 \qquad\text{in the sense of quadratic forms},
 \label{eq:ch9-operator-gap}
\end{equation}
\begin{equation}
 \|e^{-tH}P_0^\perp\|_{\mathcal H\to\mathcal H}\le e^{-mt}
 \qquad\text{for every }t\ge0,
 \label{eq:ch9-semigroup-gap}
\end{equation}
and
\begin{equation}
 \operatorname{spec}(H)\subset\{0\}\cup[m,\infty).
 \label{eq:ch9-spectral-gap}
\end{equation}
Consequently, $\mathfrak m(\mathfrak t)$ is the bottom of the spectrum of $H$ on the vacuum-orthogonal subspace.
\end{proposition}

\begin{proof}
The representation theorem for closed nonnegative forms gives
\begin{equation}
 \mathfrak t(f,f)=\|H^{1/2}f\|_2^2
 \label{eq:ch9-form-operator-representation}
\end{equation}
for $f\in\operatorname{Dom}(\mathfrak t)=\operatorname{Dom}(H^{1/2})$.  Thus \eqref{eq:ch9-form-gap} and \eqref{eq:ch9-operator-gap} are the same statement.  By the spectral theorem, \eqref{eq:ch9-operator-gap} is equivalent to the support condition \eqref{eq:ch9-spectral-gap}.  Applying the bounded Borel function $\lambda\mapsto e^{-t\lambda}$ to the spectral resolution of $H$ gives \eqref{eq:ch9-semigroup-gap}.  Conversely, if \eqref{eq:ch9-semigroup-gap} holds, then for every $f\perp\mathbf 1$ the spectral measure $\nu_f$ of $H$ satisfies
\begin{equation}
 \int_{[0,\infty)}e^{-2t\lambda}\,\nu_f(\dd\lambda)
 \le e^{-2mt}\|f\|_2^2.
 \label{eq:ch9-spectral-measure-semigroup}
\end{equation}
If $\nu_f([0,m-\varepsilon])>0$ for some $\varepsilon>0$, the left-hand side of \eqref{eq:ch9-spectral-measure-semigroup} would be bounded below by
\begin{equation}
 e^{-2t(m-\varepsilon)}\nu_f([0,m-\varepsilon]),
 \label{eq:ch9-semigroup-contradiction}
\end{equation}
which contradicts \eqref{eq:ch9-spectral-measure-semigroup} as $t\to\infty$.  Therefore every vacuum-orthogonal spectral measure is supported in $[m,\infty)$, proving \eqref{eq:ch9-spectral-gap}.
\end{proof}

The ultraviolet recursion constructed in the preceding section produces a physical scale by dimensional transmutation.  The following result isolates that conclusion in a form that is independent of a particular coupling scheme.

\begin{definition}[Controlled reciprocal recursion]
\label{def:ch9-reciprocal-recursion}
Fix $L>1$, $\beta_0>0$, $c_{\mathrm{rec}}\in\mathbb R$, and $C_R\ge0$.  A positive sequence $(y_n)_{n\ge0}$ is a controlled reciprocal recursion if
\begin{equation}
 y_{n+1}=y_n+2\beta_0+\frac{c_{\mathrm{rec}}}{y_n}+r_n,
 \qquad
 |r_n|\le\frac{C_R}{y_n^2}.
 \label{eq:ch9-reciprocal-recursion}
\end{equation}
The corresponding lattice spacings are
\begin{equation}
 a_n=a_{\mathrm{phys}}L^{-n}.
 \label{eq:ch9-lattice-spacings}
\end{equation}
Here \(n\) denotes distance toward the cutoff in a scalar reciprocal sequence, not forward iteration of an inverse renormalization map on the irrelevant Banach space. In the application, exact compatibility of the finite horizons in Hypothesis~\ref{hyp:ch8-bare-transversality} identifies \(y_n=u_{N-n,N}^{-2}\) for every \(N\geq n\), with the same fixed terminal normalization. The inverse scalar expansion gives \(c_{\mathrm{rec}}=2\beta_1^{\mathrm{cg}}-3\beta_0^2\), and \(\beta_0=b_0\log L\). Under the summably defective alternative, the cutoff quantities are compared directly in the proof of Theorem~\ref{thm:ch9-dimensional-transmutation}, without asserting an exactly identical reciprocal sequence across horizons.
\end{definition}

\begin{lemma}[Linear growth of the reciprocal coupling]
\label{lem:ch9-linear-growth}
For some $Y_*=Y_*(\beta_0,|c_{\mathrm{rec}}|,C_R)$, whenever $y_0\ge Y_*$, the recursion \eqref{eq:ch9-reciprocal-recursion} is strictly increasing and satisfies
\begin{equation}
 y_0+\beta_0n\le y_n\le y_0+3\beta_0n
 \qquad(n\ge0).
 \label{eq:ch9-linear-growth}
\end{equation}
\end{lemma}

\begin{proof}
Choose $Y_*$ so large that
\begin{equation}
 \frac{|c_{\mathrm{rec}}|}{Y_*}+\frac{C_R}{Y_*^2}\le\beta_0.
 \label{eq:ch9-Ystar-condition}
\end{equation}
If $y_n\ge Y_*$, then \eqref{eq:ch9-reciprocal-recursion} and \eqref{eq:ch9-Ystar-condition} give
\begin{equation}
 \beta_0\le y_{n+1}-y_n\le3\beta_0.
 \label{eq:ch9-increment-bounds}
\end{equation}
In particular $y_{n+1}>y_n\ge Y_*$.  Induction therefore proves that \eqref{eq:ch9-increment-bounds} holds for every $n$, and summation yields \eqref{eq:ch9-linear-growth}.
\end{proof}

\begin{theorem}[Existence of the dimensionally transmuted scale]
\label{thm:ch9-dimensional-transmutation}
Let $(y_n)$ satisfy Definition~\ref{def:ch9-reciprocal-recursion} with $y_0\ge Y_*$, where $Y_*$ is as in Lemma~\ref{lem:ch9-linear-growth}.  Define
\begin{equation}
 c_L=\frac{\log L}{2\beta_0},
 \qquad
 \theta=\frac{c_{\mathrm{rec}}\log L}{4\beta_0^2},
 \label{eq:ch9-transmutation-exponents}
\end{equation}
and
\begin{equation}
 \Lambda_n
 =a_n^{-1}e^{-c_Ly_n}y_n^\theta.
 \label{eq:ch9-Lambda-n}
\end{equation}
Then $(\Lambda_n)$ converges to a finite strictly positive limit
\begin{equation}
 \Lambda_{\mathrm{RG}}
 =\lim_{n\to\infty}\Lambda_n\in(0,\infty).
 \label{eq:ch9-Lambda-RG}
\end{equation}
For the finite-horizon family of Theorem~\ref{thm:ch8-YM-uv-trajectory}, with \(u_{\mathrm{phys}}^{-2}\geq Y_*\) and the uniform beta estimates stated there, the corresponding cutoff quantities \(a_{\mathrm{cut},N}^{-1}e^{-c_Lu_{0,N}^{-2}}(u_{0,N}^{-2})^\theta\) likewise have a finite strictly positive limit under either compatibility alternative in Hypothesis~\ref{hyp:ch8-bare-transversality}. This limit is denoted by \(\Lambda_{\mathrm{RG}}\) in that application.
\end{theorem}

\begin{proof}
Put $d_n=y_{n+1}-y_n$.  By Lemma~\ref{lem:ch9-linear-growth}, $d_n$ is bounded and $y_n\ge y_0+\beta_0n$.  Hence $d_n/y_n\to0$ and
\begin{equation}
 \log\left(1+\frac{d_n}{y_n}\right)
 =\frac{d_n}{y_n}+O(y_n^{-2})
 =\frac{2\beta_0}{y_n}+O(y_n^{-2}),
 \label{eq:ch9-log-ratio-expansion}
\end{equation}
where the implicit constant depends only on $\beta_0$, $|c_{\mathrm{rec}}|$, $C_R$, and $y_0$.  Let $\ell_n=\log\Lambda_n$.  Since $a_{n+1}^{-1}=La_n^{-1}$, equations \eqref{eq:ch9-reciprocal-recursion} and \eqref{eq:ch9-log-ratio-expansion} give
\begin{align}
 \ell_{n+1}-\ell_n
 &=\log L-c_Ld_n
 +\theta\log\left(1+\frac{d_n}{y_n}\right)
 \notag\\
 &=\log L-2\beta_0c_L
 +\frac{-c_Lc_{\mathrm{rec}}+2\beta_0\theta}{y_n}
 +O(y_n^{-2}).
 \label{eq:ch9-log-Lambda-increment}
\end{align}
The definitions in \eqref{eq:ch9-transmutation-exponents} make both the constant term and the coefficient of $y_n^{-1}$ vanish.  Thus
\begin{equation}
 |\ell_{n+1}-\ell_n|\le\frac{C}{y_n^2}
 \le\frac{C'}{(n+1)^2}.
 \label{eq:ch9-log-Lambda-summable}
\end{equation}
The series of increments converges absolutely, so $\ell_n$ has a finite real limit.  Exponentiation proves \eqref{eq:ch9-Lambda-RG}.
The same conclusion applies to the finite-horizon cutoff quantities
\begin{equation}
 \Lambda_N^{\mathrm{cut}}
 =a_{\mathrm{cut},N}^{-1}
   e^{-c_Lu_{0,N}^{-2}}(u_{0,N}^{-2})^\theta
\end{equation}
under the summably defective alternative of Hypothesis~\ref{hyp:ch8-bare-transversality}.  To compare two adjacent horizons, use the common-scale coupling \(u_{1,N+1}\) at spacing \(a_{\mathrm{cut},N}\). The finest exact scalar coarse-graining step gives the cancellation in \eqref{eq:ch9-log-Lambda-increment}, with remainder \(O(u_{0,N+1}^4)\). The compatibility bound \(|u_{1,N+1}-u_{0,N}|\le d_N(u_{0,N}^+)^3\) and the uniform envelope comparison give \(|u_{1,N+1}^{-2}-u_{0,N}^{-2}|\le C d_N\) for all sufficiently large \(N\). The derivative of \(-c_Ly+\theta\log y\) is bounded on the controlled reciprocal range. Therefore
\begin{equation}
 \bigl|\log\Lambda_{N+1}^{\mathrm{cut}}
       -\log\Lambda_N^{\mathrm{cut}}\bigr|
 \le C\bigl(d_N+(N+1)^{-2}\bigr).
\end{equation}
Both error series are summable, so the logarithms have a finite real limit and the cutoff scale has a strictly positive limit. This argument uses only the scalar step and the stated quantitative horizon compatibility, not an inverse map on the irrelevant sector. Under exact compatibility it reduces to the fixed reciprocal sequence above.
\end{proof}

\begin{remark}[A scale is not a mass gap]
\label{rem:ch9-scale-not-gap}
Theorem~\ref{thm:ch9-dimensional-transmutation} proves that an asymptotically free recursion carries a nonzero physical scale.  It does not prove that the physical Hamiltonian has an excitation at that scale or that its vacuum-orthogonal spectrum is bounded below by a positive multiple of it.  The remainder of the section identifies sufficient conditions for a bound of the form
\begin{equation}
 \mathfrak m(\mathfrak t_a)\ge c_*\Lambda_{\mathrm{RG}},
 \qquad c_*>0,
 \label{eq:ch9-target-gap-scale}
\end{equation}
with $c_*$ independent of the ultraviolet cutoff.
\end{remark} 
Local spectral control is naturally formulated after exact gauge directions and stabilizer modes have been separated by the equivariant geometry of the finite configuration space.  The analytic input used below is a Poincar\'e inequality on a bounded convex coordinate block.  The Payne-Weinberger estimate controls the normalized Lebesgue measure by the block diameter, and a bounded conditional log-density is then handled by the Holley-Stroock comparison principle \cite{r74,r75,HolleyStroock1987}.

\begingroup{}
\Dtopic{technical.30}{Local variance and conductance on the time slice}
\begin{theorem}[Payne-Weinberger inequality on a convex block]
\label{thm:ch9-payne-weinberger}
Let $\mathcal O\subset\mathbb R^d$ be a bounded connected convex domain of diameter $D$, and let $\mu_0=|\mathcal O|^{-1}\dd x$ be normalized Lebesgue measure.  Then every $f\in H^1(\mathcal O)$ satisfies
\begin{equation}
 \operatorname{Var}_{\mu_0}(f)
 \le \frac{D^2}{\pi^2}
 \int_{\mathcal O}|\nabla f|^2\dd\mu_0.
 \label{eq:ch9-payne-weinberger}
\end{equation}
\end{theorem}

\begin{proof}
This is the sharp diameter estimate for the first nonzero Neumann eigenvalue on a bounded convex domain \cite{r74}.  The higher-dimensional proof in the stated generality is supplied by \cite{r75}.
\end{proof}
\endgroup{}

\begin{lemma}[Bounded perturbation of a Poincar\'e inequality]
\label{lem:ch9-Holley-Stroock}
Let $\mu$ be a probability measure on a differentiable state space and let
\begin{equation}
 \mathcal E_\mu(f,f)=\int |\nabla f|^2\dd\mu.
 \label{eq:ch9-base-gradient-form}
\end{equation}
Take real or complex observables in the $L^2(\mu)$ form domain,
with square-integrable gradient. Suppose that for some $\lambda>0$
\begin{equation}
 \operatorname{Var}_\mu(f)\le\lambda^{-1}\mathcal E_\mu(f,f)
 \label{eq:ch9-base-Poincare}
\end{equation}
for every such $f$.  Let $W$ be bounded, real and measurable, and define
\begin{equation}
 \nu(\dd x)=Z^{-1}e^{-W(x)}\mu(\dd x),
 \qquad
 \mathcal E_\nu(f,f)=\int |\nabla f|^2\dd\nu.
 \label{eq:ch9-perturbed-measure}
\end{equation}
Then
\begin{equation}
 \operatorname{Var}_\nu(f)
 \le\frac{e^{\operatorname{osc}W}}{\lambda}
 \mathcal E_\nu(f,f),
 \qquad
 \operatorname{osc}W=\sup W-\inf W.
 \label{eq:ch9-Holley-Stroock-Poincare}
\end{equation}
\end{lemma}

\begin{proof}
Write $h=Z^{-1}e^{-W}$, and let $h_-=\operatorname*{ess\,inf}h$ and $h_+=\operatorname*{ess\,sup}h$.  Then
\begin{equation}
 \frac{h_+}{h_-}\le e^{\operatorname{osc}W}.
 \label{eq:ch9-density-ratio}
\end{equation}
For $\mathbb F=\mathbb R$ or $\mathbb C$ as appropriate, the mean
minimizes the squared distance to a constant. Comparison of the two
densities gives
\begin{align}
 \operatorname{Var}_\nu(f)
 &=\inf_{c\in\mathbb F}\int|f-c|^2h\dd\mu
 \le h_+\inf_{c\in\mathbb F}\int|f-c|^2\dd\mu
 \notag\\
 &\le\frac{h_+}{\lambda}\mathcal E_\mu(f,f)
 \le\frac{h_+}{h_-\lambda}\mathcal E_\nu(f,f).
 \label{eq:ch9-perturbation-proof}
\end{align}
Equation \eqref{eq:ch9-density-ratio} completes the proof.
\end{proof}

\begin{corollary}[Local coordinate Poincar\'e estimate]
\label{cor:ch9-local-coordinate-Poincare}
\begingroup{}
Let $\nu$ be a probability measure on a bounded convex domain $\mathcal O\subset\mathbb R^d$ of diameter at most $D$, of the form
\begin{equation}
 \nu(\dd x)=Z^{-1}e^{-U(x)}\dd x,
 \label{eq:ch9-local-coordinate-density}
\end{equation}
where $\operatorname{osc}_{\mathcal O}U\le M$.
\endgroup{}  Let $\mathcal E_{\mathrm{loc}}$ be a quadratic form satisfying
\begin{equation}
 \mathcal E_{\mathrm{loc}}(f,f)
 \ge\kappa\int_{\mathcal O}|\nabla f|^2\dd\nu
 \label{eq:ch9-local-form-domination}
\end{equation}
for some $\kappa>0$.  \begingroup{}
Then
\begin{equation}
 \operatorname{Var}_\nu(f)
 \le\frac{e^M D^2}{\kappa\pi^2}\mathcal E_{\mathrm{loc}}(f,f).
 \label{eq:ch9-local-coordinate-gap}
\end{equation}
\endgroup{}
\end{corollary}\begingroup{}

\begin{proof}
Apply Theorem~\ref{thm:ch9-payne-weinberger} to normalized Lebesgue measure on $\mathcal O$, then Lemma~\ref{lem:ch9-Holley-Stroock} with perturbation $U$, and finally \eqref{eq:ch9-local-form-domination}.
\end{proof}
\endgroup{}

\begingroup{}
\begin{hypothesis}[Uniform bounded-block coercivity]
\label{hyp:local-coercivity}
There exist dimensionless constants $D_*<\infty$, $M_*<\infty$, and $\overline\kappa_*>0$, independent of the ultraviolet cutoff, the spatial volume, the matching scale, and the patch index, with the following property.  Let $k$ be a matching scale and let $\tau_k>0$ be the physical time represented by the chosen transfer comparison step at that scale ($\tau_k=ba_k$ on the conductance branch).  The physical effective configuration space admits a finite or locally finite gauge-invariant family of controlled patches $\mathcal U_\alpha$.  After exact removal of gauge and stabilizer directions and conditioning on the exterior variables, the within-patch variance entering the decomposition is carried by a uniformly local coordinate block $\mathcal O_{\alpha,k}$.  Its coordinate dimension and physical support are bounded independently of the total volume, $\mathcal O_{\alpha,k}$ is convex with
\begin{equation}
 \operatorname{diam}(\mathcal O_{\alpha,k})\le D_*,
 \label{eq:ch9-YM-local-diameter}
\end{equation}
and the conditional effective measure has the form
\begin{equation}
 \nu_{\alpha,k}(\dd x)
 =Z_{\alpha,k}^{-1}e^{-U_{\alpha,k}(x)}\dd x,
 \qquad
 \operatorname{osc}_{\mathcal O_{\alpha,k}}U_{\alpha,k}\le M_*.
 \label{eq:ch9-YM-local-density}
\end{equation}
On each stated coordinate probability space let \(\mathfrak l_{\alpha,k}\) be the densely defined closed conservative symmetric reference Markov form with reflecting boundary conditions and domain \(H^1(\mathcal O_{\alpha,k},\nu_{\alpha,k})\), given by
\begin{equation}
 \mathfrak l_{\alpha,k}(f,f)
 =\frac{\overline\kappa_*}{\tau_k}
 \int_{\mathcal O_{\alpha,k}}|\nabla f|^2\dd\nu_{\alpha,k}.
 \label{eq:ch9-YM-local-form-domination}
\end{equation}
The oscillation bound on \(U_{\alpha,k}\) makes the weighted Sobolev norm equivalent to the ordinary one on the bounded convex block. The associated nonnegative self-adjoint generator \(L_{\alpha,k}\) is defined through this form, with \(\mathbf1\) in its zero space; no differentiability of the density or formal differential expression is required. An unbounded physical localized form \(\mathcal E_{\alpha,k}\) which independently dominates \(\mathfrak l_{\alpha,k}\) retains the same generator-level Poincar\'e estimate. Neither the bounded physical compression nor the bounded cell forms below are required to dominate this gradient form.
All chart Jacobians, orbit-volume factors, and local counterterms are included in $U_{\alpha,k}$, and no nonlocal gauge selector enters the construction of the blocks.  A locally finite family may be used as a geometric cover for constructing these charts.  The finite-partition gluing theorem below is applied only to the genuinely finite positive-mass partition at fixed finite spatial volume specified in Hypothesis~\ref{hyp:conductance}; the infinite-volume conclusion is obtained separately through the vacuum-compatible Mosco limit.
\end{hypothesis}
\endgroup{}

\begingroup{}
\begin{theorem}[Uniform blockwise Poincar\'e inequality]
\label{thm:local-poincare}
Under Hypothesis~\ref{hyp:local-coercivity}, each stated controlled coordinate probability space satisfies
\begin{equation}
 \operatorname{Var}_{\nu_{\alpha,k}}(f)
 \le\lambda_{\mathrm{loc},k}^{-1}
 \mathfrak l_{\alpha,k}(f,f),
 \qquad
 \lambda_{\mathrm{loc},k}
 =\frac{\overline\kappa_*\pi^2e^{-M_*}}
 {\tau_kD_*^2}.
 \label{eq:ch9-uniform-local-gap}
\end{equation}
Write \(\ell_{\mathrm{geom}}=\tau_k\lambda_{\mathrm{loc},k}=\overline\kappa_*\pi^2e^{-M_*}/D_*^2\). The reference generator satisfies \(L_{\alpha,k}|_{\mathbf1^\perp}\ge\ell_{\mathrm{geom}}/\tau_k\). Its kernel \(R_{\alpha,k}^{\mathrm{ref}}=e^{-\tau_kL_{\alpha,k}}\) preserves constants and is reversible, positive and contractive, and its bounded form satisfies, on all \(L^2(\nu_{\alpha,k})\),
\begin{equation}
 0\le\frac{\langle f,(I-R_{\alpha,k}^{\mathrm{ref}})f\rangle}{\tau_k}
 \le\frac{\|f\|^2}{\tau_k},\qquad
 \frac{\langle f,(I-R_{\alpha,k}^{\mathrm{ref}})f\rangle}{\tau_k}
 \ge\frac{1-e^{-\ell_{\mathrm{geom}}}}{\tau_k}
 \operatorname{Var}_{\nu_{\alpha,k}}(f).
\end{equation}
If these coordinates describe only a law conditioned on exterior variables, these estimates control that conditional variance only. A full-cell conclusion requires the identification or additional local input specified in Hypothesis~\ref{hyp:conductance}. An unbounded physical localized form independently dominating \(\mathfrak l_{\alpha,k}\) obeys the generator-form estimate with constant \(\lambda_{\mathrm{loc},k}\).
\end{theorem}

\begin{proof}
Apply Corollary~\ref{cor:ch9-local-coordinate-Poincare} with $D=D_*$, $M=M_*$, and $\kappa=\overline\kappa_*/\tau_k$. The resulting form bound gives the stated spectral lower edge of $L_{\alpha,k}$ on the centered space. The conservative symmetric Markov form gives a constant-preserving self-adjoint Markov semigroup; its own spectral calculus gives $0\le R_{\alpha,k}^{\mathrm{ref}}\le I$ and the displayed transition-form inequalities. The latter are bounded forms and therefore hold on all $L^2$, not only the reference generator domain. This argument exponentiates $L_{\alpha,k}$ itself; it makes no exponential operator-order comparison between different generators. A physical form dominating the reference form inherits its Poincar\'e inequality directly.
\end{proof}
\endgroup{}

\begingroup{}
\begin{remark}[Local scope and the free endpoint]
\label{rem:ch9-local-scope}
The estimate above is deliberately a bounded-block statement.  It is not applied to a single coordinate chart whose dimension or diameter grows with the spatial volume.  For a volume-growing Gaussian chart with Hessian $-\Delta_\Lambda+m^2$, a volume-uniform lower Hessian bound is $m^2$ and would already assume the positive mass that the argument is meant to establish.  No such inference is used here: passage from bounded conditional blocks to a full volume-uniform inequality remains entirely in the separately stated bridge, IMS, and high-sector hypotheses below.  If a future construction replaces the bounded blocks by growing charts, it must supply an independent volume-uniform local-to-global estimate, such as a proved approximate-tensorization bound, rather than appeal to local convexity alone.

At the free endpoint $\beta=0$, the reference measure is product Haar measure.  For a compact simple group with a fixed bi-invariant metric, normalized Haar measure has Poincar\'e constant equal to the first nonzero Casimir eigenvalue, and Theorem~\ref{thm:appE-Poincare-tensorization} preserves that constant on finite products independently of the number of edges.  Restriction to the gauge-invariant subspace cannot lower this variational constant.  This verifies the unbounded generator-form product-reference endpoint only; the bounded conductance forms require the transition estimates and comparison below.  For $\beta>0$, a global Holley-Stroock comparison pays the oscillation of the full Wilson action, which grows with the number of plaquettes; it therefore supplies no volume-uniform continuation and is not used in place of the controlled-block hypotheses.
\end{remark}
\endgroup{}
Local coercivity does not imply a global spectral gap when the equilibrium measure has narrow bottlenecks or nearly disconnected components.  Decomposition theorems for reversible Markov processes quantify the additional inter-region control that is needed \cite{r77,r78}.  The first result is purely measure theoretic.

\begin{lemma}[Law of total variance]
\label{lem:ch9-total-variance}
Let $\mathcal G\subset\mathcal F$ be a sub-$\sigma$-algebra and let $f\in L^2(\mu)$.  Then
\begin{equation}
 \operatorname{Var}_\mu(f)
 =\mathbb E_\mu\!\left[\operatorname{Var}(f\mid\mathcal G)\right]
 +\operatorname{Var}_\mu\!\left(\mathbb E[f\mid\mathcal G]\right).
 \label{eq:ch9-total-variance}
\end{equation}
\end{lemma}

\begin{proof}
Write $f-\mathbb Ef=(f-\mathbb E[f\mid\mathcal G])+(\mathbb E[f\mid\mathcal G]-\mathbb Ef)$.  The two summands are orthogonal in $L^2(\mu)$ because the first has conditional expectation zero and the second is $\mathcal G$-measurable.  Taking squared norms gives \eqref{eq:ch9-total-variance}.
\end{proof}

\begin{theorem}[Defective finite-partition gluing]
\label{thm:ch9-defective-gluing}
Let $X=\bigsqcup_{i\in I}X_i$ be a finite measurable partition with $p_i=\mu(X_i)>0$, and let $\mu_i$ be the normalized conditional measures.  Let $\mathcal E$ be a nonnegative quadratic form on $L^2(\mu)$.  Suppose that local forms $\mathcal E_i$ and a coarse form $\mathcal E_{\mathrm c}$ satisfy
\begin{equation}
 \operatorname{Var}_{\mu_i}(f)
 \le\lambda_i^{-1}\mathcal E_i(f,f),
 \qquad
 \operatorname{Var}_p(\bar f)
 \le\lambda_{\mathrm c}^{-1}\mathcal E_{\mathrm c}(\bar f,\bar f),
 \label{eq:ch9-local-coarse-Poincare}
\end{equation}
where $\bar f_i=\int_{X_i}f\dd\mu_i$ and
\begin{equation}
 \operatorname{Var}_p(\bar f)
 =\sum_i p_i\left|\bar f_i-\sum_jp_j\bar f_j\right|^2.
 \label{eq:ch9-coarse-variance}
\end{equation}
Assume that there are constants $A>0$ and $\delta_{\mathrm{gl}}\ge0$ such that
\begin{equation}
 \sum_i p_i\mathcal E_i(f,f)
 +\mathcal E_{\mathrm c}(\bar f,\bar f)
 \le A\mathcal E(f,f)
 +\delta_{\mathrm{gl}}\sum_i p_i\operatorname{Var}_{\mu_i}(f).
 \label{eq:ch9-defective-domination}
\end{equation}
Set
\begin{equation}
 \lambda_*=\min\left\{\lambda_{\mathrm c},\min_i\lambda_i\right\}.
 \label{eq:ch9-lambda-star}
\end{equation}
If $\delta_{\mathrm{gl}}<\lambda_*$, then
\begin{equation}
 \operatorname{Var}_\mu(f)
 \le\frac{A}{\lambda_*-\delta_{\mathrm{gl}}}\mathcal E(f,f).
 \label{eq:ch9-defective-global-Poincare}
\end{equation}
\end{theorem}

\begin{proof}
By Lemma~\ref{lem:ch9-total-variance},
\begin{equation}
 \operatorname{Var}_\mu(f)
 =\sum_i p_i\operatorname{Var}_{\mu_i}(f)
 +\operatorname{Var}_p(\bar f).
 \label{eq:ch9-partition-total-variance}
\end{equation}
Using \eqref{eq:ch9-local-coarse-Poincare} and the definition of $\lambda_*$,
\begin{equation}
 \operatorname{Var}_\mu(f)
 \le\lambda_*^{-1}
 \left(
 \sum_i p_i\mathcal E_i(f,f)
 +\mathcal E_{\mathrm c}(\bar f,\bar f)
 \right).
 \label{eq:ch9-gluing-first-bound}
\end{equation}
Equation \eqref{eq:ch9-defective-domination} and the elementary bound
\begin{equation}
 \sum_i p_i\operatorname{Var}_{\mu_i}(f)
 \le\operatorname{Var}_\mu(f)
 \label{eq:ch9-within-below-total}
\end{equation}
therefore imply
\begin{equation}
 \operatorname{Var}_\mu(f)
 \le\frac{A}{\lambda_*}\mathcal E(f,f)
 +\frac{\delta_{\mathrm{gl}}}{\lambda_*}\operatorname{Var}_\mu(f).
 \label{eq:ch9-gluing-absorption}
\end{equation}
Since $\delta_{\mathrm{gl}}<\lambda_*$, the variance term can be absorbed, yielding \eqref{eq:ch9-defective-global-Poincare}.
\end{proof}

\begin{theorem}[Conditional-variance gluing]
\label{thm:variance-gluing}
Let $X=G\sqcup B$ be a measurable two-region partition with both regions of positive measure.  Assume local Poincar\'e inequalities with constants $\lambda_G$ and $\lambda_B$, a two-state coarse Poincar\'e inequality with constant $\lambda_{\mathrm c}$, write $\bar f$ for the corresponding two-component vector of conditional means, and assume the exact form domination
\begin{equation}
 \mu(G)\mathcal E_G(f,f)
 +\mu(B)\mathcal E_B(f,f)
 +\mathcal E_{\mathrm c}(\bar f,\bar f)
 \le\mathcal E(f,f).
 \label{eq:ch9-exact-two-region-domination}
\end{equation}
Then
\begin{equation}
 \operatorname{Var}_\mu(f)
 \le
 \min\{\lambda_G,\lambda_B,\lambda_{\mathrm c}\}^{-1}
 \mathcal E(f,f).
 \label{eq:ch9-two-region-gap}
\end{equation}
\end{theorem}

\begin{proof}
Apply Theorem~\ref{thm:ch9-defective-gluing} with $I=\{G,B\}$, $A=1$, and $\delta_{\mathrm{gl}}=0$.
\end{proof}

The coarse Poincar\'e inequality may be obtained from a conductance estimate.  Let $K$ be a reversible Markov kernel on $(X,\mu)$ and define the symmetric measure
\begin{equation}
 J(\dd x,\dd y)=\mu(\dd x)K(x,\dd y).
 \label{eq:ch9-symmetric-edge-measure}
\end{equation}
Its Dirichlet form is
\begin{equation}
 \mathcal E_K(f,f)
 =\frac12\int_{X\times X}|f(x)-f(y)|^2J(\dd x,\dd y).
 \label{eq:ch9-Markov-Dirichlet-form}
\end{equation}

\begin{definition}[Conductance]
\label{def:ch9-conductance}
The conductance of $K$ is
\begin{equation}
 \operatorname{Cond}(K)
 =\inf_{0<\mu(A)\le1/2}
 \frac{J(A,A^{\mathrm c})}{\mu(A)}.
 \label{eq:ch9-conductance}
\end{equation}
For this bound with a real conductance we set $\operatorname{Cond}(K)=0$ if there are no admissible sets.
\end{definition}

\begin{theorem}[Cheeger inequality for a reversible kernel]
\label{thm:ch9-Cheeger}
Every $f\in L^2(\mu)$ in the form domain of \eqref{eq:ch9-Markov-Dirichlet-form} satisfies
\begin{equation}
 \mathcal E_K(f,f)
 \ge\frac{\operatorname{Cond}(K)^2}{2}\operatorname{Var}_\mu(f).
 \label{eq:ch9-Cheeger-gap}
\end{equation}
\end{theorem}

\begin{proof}
The argument is the coarea proof of the reversible Cheeger inequality \cite{r79}.  First let $g\ge0$ be bounded and supported on a set of measure at most $1/2$.  Put $A_t=\{g>t\}$.  By the layer-cake representation and symmetry of $J$,
\begin{align}
 \int|g(x)^2-g(y)^2|J(\dd x,\dd y)
 &=\int_0^\infty 4tJ(A_t,A_t^{\mathrm c})\dd t
 \notag\\
 &\ge2\operatorname{Cond}(K)\int g^2\dd\mu.
 \label{eq:ch9-coarea-lower}
\end{align}
On the other hand, Cauchy-Schwarz and the Markov property give
\begin{align}
 \int|g(x)^2-g(y)^2|\dd J
 &\le
 \left(\int(g(x)-g(y))^2\dd J\right)^{1/2}
 \left(\int(g(x)+g(y))^2\dd J\right)^{1/2}
 \notag\\
 &\le2\sqrt{2\mathcal E_K(g,g)}\,\|g\|_2.
 \label{eq:ch9-coarea-upper}
\end{align}
Combining \eqref{eq:ch9-coarea-lower} and \eqref{eq:ch9-coarea-upper} yields
\begin{equation}
 \mathcal E_K(g,g)
 \ge\frac{\operatorname{Cond}(K)^2}{2}\|g\|_2^2.
 \label{eq:ch9-one-sided-Cheeger}
\end{equation}

Let $\operatorname{med}(f)$ be a median of a real-valued bounded $f$, and set
\begin{equation}
 g_+=(f-\operatorname{med}(f))_+,
 \qquad
 g_-=(\operatorname{med}(f)-f)_+.
 \label{eq:ch9-median-parts}
\end{equation}
Each support has measure at most $1/2$.  The elementary pointwise inequality
\begin{equation}
 (g_+(x)-g_+(y))^2+(g_-(x)-g_-(y))^2
 \le(f(x)-f(y))^2
 \label{eq:ch9-contraction-parts}
\end{equation}
implies
\begin{equation}
 \mathcal E_K(f,f)
 \ge\mathcal E_K(g_+,g_+)+\mathcal E_K(g_-,g_-).
 \label{eq:ch9-energy-split}
\end{equation}
Applying \eqref{eq:ch9-one-sided-Cheeger} to $g_+$ and $g_-$ gives
\begin{equation}
 \mathcal E_K(f,f)
 \ge\frac{\operatorname{Cond}(K)^2}{2}
 \int(f-\operatorname{med}(f))^2\dd\mu
 \ge\frac{\operatorname{Cond}(K)^2}{2}\operatorname{Var}_\mu(f).
 \label{eq:ch9-median-Cheeger}
\end{equation}
Truncating a real $f$ to $[-R,R]$ does not increase the energy and gives convergence in $L^2(\mu)$ as $R\to\infty$.  Passing to the limit in the variance proves the bound for real $f$.  For complex $f$, add the estimates for its real and imaginary parts.
\end{proof}

For a finite partition $X=\bigsqcup_iX_i$, retain the cells of mass $p_i=\mu(X_i)>0$.  The projected kernel is
\begin{equation}
 \overline K(i,j)
 =\frac{J(X_i,X_j)}{p_i}.
 \label{eq:ch9-projected-kernel}
\end{equation}
It is reversible with stationary measure $p$, and its conductance controls the coarse Poincar\'e constant through Theorem~\ref{thm:ch9-Cheeger}.  The remaining issue is comparison of its coarse form with the physical form.

\begingroup{}
Let $H_k=-a_k^{-1}\log T_k$ be the matching-scale physical Hamiltonian and fix an integer $b\ge1$, independent of cutoff and volume.  Put $\tau_k=ba_k$.  For the conductance branch let $Y_t$ be the coarse spatial time-zero configuration translated by $t$ lattice steps, let $\nu_k$ be its stationary law, and let $(X_k,\mu_k)$ be the gauge-orbit space with its induced law.  Gauge-invariant functions of $Y_0$ are thus identified with $L^2(X_k,\mu_k)$.  The single-slice isometry $J_1$ of Lemma~\ref{lem:ch6-single-slice} gives the reversible compression $P_b=J_1^*T_k^bJ_1$.  Throughout the conductance argument the form on this slice space is
\begin{equation}
 \mathcal E_k^{\mathrm{step}}(f,f)
 :=\tau_k^{-1}\langle f,(I-P_b)f\rangle
 =\tau_k^{-1}\langle J_1f,(I-T_k^b)J_1f\rangle.
\end{equation}
The projected probability kernel $\overline K_k$ is constructed from $P_b$ and is assigned the same physical duration $\tau_k$.  Its coarse form is
\begin{equation}
 \mathcal E^{\mathrm{phys}}_{\mathrm c,k}(g,g)
 =\tau_k^{-1}\mathcal E_{\overline K_k}(g,g),
 \label{eq:ch9-physical-coarse-form}
\end{equation}
and Theorem~\ref{thm:ch9-Cheeger} gives
\begin{equation}
 \mathcal E^{\mathrm{phys}}_{\mathrm c,k}(g,g)
 \ge\frac{\operatorname{Cond}(\overline K_k)^2}{2\tau_k}
 \operatorname{Var}_p(g).
 \label{eq:ch9-physical-Cheeger}
\end{equation}
Hypothesis~\ref{hyp:conductance} requires compatible conditional cell forms for this same compression; all these forms carry physical-energy units.
\endgroup{}

\begin{hypothesis}[Uniform inter-patch conductance and bridge control]
\label{hyp:conductance}
\begingroup{}
At matching scale $k$ and each fixed finite spatial volume there is a finite gauge-invariant measurable partition
\begin{equation}
 X_k=\bigsqcup_{i\in I_k}X_{i,k},
 \qquad
 |I_k|<\infty,
 \qquad
 p_{i,k}:=\mu_k(X_{i,k})>0,
 \qquad
 I_k=I_k^{\mathrm{ctrl}}\sqcup I_k^{\mathrm{LF}}.
 \label{eq:ch9-YM-finite-positive-partition}
\end{equation}
The cells indexed by $I_k^{\mathrm{ctrl}}$ are the controlled bounded blocks, while the cells indexed by $I_k^{\mathrm{LF}}$ cover the complete large-field region.  Below write $p_i=p_{i,k}$ and let $\mu_i$ be the normalized conditional measure on $X_{i,k}$.

\begingroup{}%
For the conductance branch use the single-slice embedding on the gauge-orbit probability space $(X_k,\mu_k)$, with
\begin{equation}
 J_1:L^2(X_k,\mu_k)\longrightarrow\mathcal H_k,
 \qquad J_1\mathbf1=\Omega_k.
\end{equation}
The compression is
\begin{equation}
 \mathsf K_k:=P_b=J_1^*T_k^bJ_1,
 \qquad \tau_k=ba_k.
\end{equation}
The two-time pairing gives
\begin{equation}
 (\mathsf K_k f)(Y_0)=\mathbb E[f(Y_b)\mid Y_0],
 \qquad \mathsf K_k\mathbf1=\mathbf1,
\end{equation}
where $f$ is read as a gauge-invariant function of the raw slice configuration.  The symmetric edge measure on the quotient is
\begin{equation}
 \mathsf M_k(\dd x,\dd y)
 :=\mu_k(\dd x)\mathsf K_k(x,\dd y)
 =\mu_k(\dd y)\mathsf K_k(y,\dd x),
\end{equation}
the pushforward of $\nu_k(\dd y)P_b(y,\dd y')$ under the two quotient maps.  The cells are gauge-invariant coarse cells, and
\begin{equation}
 \overline K_k(i,j)
 =\frac{\mathsf M_k(X_{i,k}\times X_{j,k})}{p_{i,k}}.
\end{equation}
This construction requires no unitary from $\mathcal H_k$ onto the slice space and no identity $P_{n+m}=P_nP_m$.\endgroup{}

For every cell let \(\mu_{i,k}=\mu_i\) be its actual normalized conditional measure and choose a reversible Markov contraction \(K_{i,k}^{\mathrm{loc}}\) on \(L^2(\mu_{i,k})\). The cell form used throughout this hypothesis is exactly \(\mathcal E_{i,k}^{\mathrm{step}}(f,f)=\tau_k^{-1}\langle f,(I-K_{i,k}^{\mathrm{loc}})f\rangle_{\mu_{i,k}}\), defined on all of that space, with \(0\le\mathcal E_{i,k}^{\mathrm{step}}(f,f)\le2\tau_k^{-1}\|f\|^2\). Write \(\mathcal E_{P_b,k}^{\mathrm{step}}=\mathcal E_k^{\mathrm{step}}\) for the actual physical compression form. These chosen cell forms are not inferred by restricting or disintegrating the reference gradient forms. For a controlled cell whose complete measure and centered variance are identified with a coordinate probability space of Hypothesis~\ref{hyp:local-coercivity}, transport its reference generator to \(L^2(\mu_{i,k})\), call it \(L_{i,k}\), and put \(R_{i,k}=e^{-\tau_kL_{i,k}}\). Theorem~\ref{thm:local-poincare} then gives its full-cell bounded transition estimate. To use another chosen kernel, require a separately established bounded-form comparison
\begin{equation}
 \mathcal E_{i,k}^{\mathrm{step}}(f,f)
 \ge\frac{\eta_*}{\tau_k}\langle f,(I-R_{i,k})f\rangle_{\mu_{i,k}}
 \qquad(f\in L^2(\mu_{i,k})),
\end{equation}
with \(0<\eta_*\le1\) uniform in cutoff, spatial volume, matching scale, cell, exterior data, boundary data, gauge-orbit stratum and large-field history. The value \(\eta_*=1\) follows when the chosen kernel equals this reference kernel, and otherwise requires that actual comparison. A frozen-exterior estimate gives only \(\mathbb E[\operatorname{Var}(f\mid\mathrm{exterior})]\); the further term \(\operatorname{Var}(\mathbb E[f\mid\mathrm{exterior}])\) in the full-cell variance is not removed by integration, and exterior-dependent functions remain in the kernel of a frozen-exterior generator. Where the required full-cell identification and bounded comparison are unavailable, the full-cell inequality below is an independent local kernel-coercivity input, with its displayed constant a prescribed target rather than a consequence of conditional geometry. The same chosen uniform \(\eta_*\) and bound must be certified on all controlled cells before they are used in gluing. The physical transfer operator \(T_k\) is injective and the centered slice space is nonzero, so \(P_b\) is a positive injective contraction on that space. For every \(i\in I_k^{\mathrm{ctrl}}\), require on all \(L^2(\mu_{i,k})\)
\begin{equation}
 \operatorname{Var}_{\mu_i}(f)
 \le \lambda_{i,k}^{-1}\mathcal E_{i,k}^{\mathrm{step}}(f,f),
 \qquad
 \tau_k\lambda_{i,k}\ge\ell_{\mathrm{ctrl}},
 \qquad
 \ell_{\mathrm{ctrl}}:=\eta_*(1-e^{-\ell_{\mathrm{geom}}})>0.
 \label{eq:ch9-YM-controlled-cell-gap}
\end{equation}
The reference construction proves this bound only in the full-cell cases just specified; in the remaining cases it is part of the independent local input. The same duration \(\tau_k=ba_k\) is used in every reference transition, chosen cell form, physical compression, coarse form and bridge; the fixed matching integer \(b\) is distinct from the preceding chain factors \(b_k\). No reference semigroup identity is asserted for the blocked family \(P_n\).
For every $i\in I_k^{\mathrm{LF}}$, the same chosen bounded local kernel form satisfies the following additional model-dependent inequality on all $L^2(\mu_{i,k})$:
\begin{equation}
 \operatorname{Var}_{\mu_i}(f)
 \le \lambda_{\mathrm{LF},i,k}^{-1}\mathcal E_{i,k}^{\mathrm{step}}(f,f),
 \qquad
 \tau_k\lambda_{\mathrm{LF},i,k}
 \ge\ell_{\mathrm{LF},*}>0.
 \label{eq:ch9-YM-large-field-cell-gap}
\end{equation}
The lower bound in \eqref{eq:ch9-YM-large-field-cell-gap} is uniform in the ultraviolet cutoff, spatial volume, matching scale, partition cell, boundary data, gauge-orbit stratum, and large-field history.  A finite subdivision into coordinate blocks supplies reference-generator estimates where Hypothesis~\ref{hyp:local-coercivity} applies; a full-cell bounded-kernel conclusion still requires the complete measure and variance identification and the chosen bounded-form comparison, or the independently imposed local kernel inequality.  For notational purposes, set $\lambda_{i,k}:=\lambda_{\mathrm{LF},i,k}$ for $i\in I_k^{\mathrm{LF}}$.  Set
\begin{equation}
 \ell_{\mathrm{cell}}:=\min\{\ell_{\mathrm{ctrl}},\ell_{\mathrm{LF},*}\}>0.
 \label{eq:ch9-YM-all-cell-minimum}
\end{equation}
For this finite partition the projected reversible kernel \eqref{eq:ch9-projected-kernel} has conductance
\begin{equation}
 \operatorname{Cond}(\overline K_k)\ge\operatorname{Cond}_*>0
 \label{eq:ch9-YM-coarse-conductance}
\end{equation}
uniformly in cutoff and volume.  For exactly the bounded cell forms selected above and the actual compression $P_b$, require dimensionless constants $A_*>0$ and $\delta_{\mathrm{gl},*}\ge0$, independent of cutoff, volume, matching scale, cell, exterior data, boundary data, gauge-orbit stratum and large-field history, such that the bridge below holds for every $f\in L^2(\mu_k)$. This is a separate dynamical comparison; geometry, a reference-generator gap, reversibility and conservation do not establish it:
\begin{equation}
 \sum_i p_i\mathcal E_{i,k}^{\mathrm{step}}(f,f)
 +\mathcal E^{\mathrm{phys}}_{\mathrm c,k}(\bar f,\bar f)
 \le A_*\mathcal E_{P_b,k}^{\mathrm{step}}(f,f)
 +\frac{\delta_{\mathrm{gl},*}}{\tau_k}
 \sum_i p_i\operatorname{Var}_{\mu_i}(f),
 \label{eq:ch9-YM-physical-defective-domination}
\end{equation}
and
\begin{equation}
 q_*:=\min\left\{\ell_{\mathrm{ctrl}},\ell_{\mathrm{LF},*},
 \frac{\operatorname{Cond}_*^2}{2}\right\}-\delta_{\mathrm{gl},*}>0.
 \label{eq:ch9-YM-bridge-smallness}
\end{equation}
\endgroup{}
The construction includes every large-field component with nonzero stationary mass and does not suppress transitions by an auxiliary mass or horizon regulator. The strict margin in \eqref{eq:ch9-YM-bridge-smallness} is required uniformly for these bounded forms and comparisons; it is not inherited from a generator-form margin. All local forms, the physical compression form and the finite projected form are bounded on their stated spaces, and the conditional-mean map $f\mapsto\bar f$ is contractive.
\end{hypothesis}

\begingroup{}
The conductance estimate bounds the compression on the gauge-invariant slice space.  It gives a lower bound for the physical form restricted to $\operatorname{Ran}J_1$, not for its orthogonal complement.  The matching package below supplies a separate estimate on that complement and the cross term.  The compression discrepancy is zero by definition, while its cross defect need not vanish.  The IMS-Feshbach terminal branch does not use this kernel.
\endgroup{}

\begin{corollary}[Global gap from patch gaps and conductance]
\label{cor:ch9-conductance-global-gap}
\begingroup{}
Under Hypotheses~\ref{hyp:local-coercivity} and~\ref{hyp:conductance}, the time-normalized single-slice compression form satisfies
\begin{equation}
 \mathcal E_k^{\mathrm{step}}(f,f)
 \geq\lambda_{\mathrm{dec},k}\operatorname{Var}_{\mu_k}(f),
\end{equation}
where
\begin{equation}
 \lambda_{\mathrm{dec},k}=\frac{q_*}{A_*\tau_k}>0.
 \label{eq:ch9-decomposition-gap}
\end{equation}
At $k=k_*(a)$, if the matching-time comparison \eqref{eq:ch9-matching-time-scale} holds, define
\begin{equation}
 \widehat m_{\mathrm{cond}}:=\frac{q_*}{A_*c_\tau^+}>0.
 \label{eq:ch9-conductance-dimensionless-gap}
\end{equation}
Let $m_{\mathrm{cond},k}$ denote the gap of the slice operator $-\tau_k^{-1}\log P_b$ on the centered slice space.  Injectivity of $P_b$ and nontriviality of this space give
\begin{equation}
 0<\tau_k\lambda_{\mathrm{dec},k}<1,
 \qquad
 m_{\mathrm{cond},k}
 \geq-\frac{1}{\tau_k}
 \log\!\left(1-\tau_k\lambda_{\mathrm{dec},k}\right)
 \geq\lambda_{\mathrm{dec},k}.
\end{equation}
Consequently, the single-slice compression gives
\begin{equation}
 m_{\mathrm{cond},k_*(a)}
 \geq\lambda_{\mathrm{dec},k_*(a)}
 \geq\widehat m_{\mathrm{cond}}\Lambda_{\mathrm{RG}}.
 \label{eq:ch9-conductance-matching-gap}
\end{equation}
\endgroup{}
\end{corollary}\begingroup{}

\begin{proof}
The partition \eqref{eq:ch9-YM-finite-positive-partition} is finite and contains every positive-mass controlled and large-field cell. Equations \eqref{eq:ch9-YM-controlled-cell-gap} and \eqref{eq:ch9-YM-large-field-cell-gap} supply full-cell Poincar\'e bounds for the exact bounded forms \(\mathcal E_{i,k}^{\mathrm{step}}\) used in the bridge, with \(\tau_k\min_i\lambda_{i,k}\ge\ell_{\mathrm{cell}}\); a conditional coordinate estimate alone is not used for this step. Equation \eqref{eq:ch9-physical-Cheeger} supplies the coarse constant \(\operatorname{Cond}_*^2/(2\tau_k)\). Apply Theorem~\ref{thm:ch9-defective-gluing} to the bridge \eqref{eq:ch9-YM-physical-defective-domination}, with \(\mathcal E=\mathcal E_{P_b,k}^{\mathrm{step}}=\mathcal E_k^{\mathrm{step}}\) and \(\delta_{\mathrm{gl}}=\delta_{\mathrm{gl},*}/\tau_k\). All its inequalities hold on the full \(L^2(\mu_k)\) space, so the independently required positive margin \(q_*\) gives exactly \eqref{eq:ch9-decomposition-gap}.  Let $\mathfrak m_k^{\mathrm{step}}$ be the optimal lower edge of $\mathcal E_k^{\mathrm{step}}$ on the centered slice space.  The injectivity of $P_b$ and nonvacuity of the centered slice space in Hypothesis~\ref{hyp:conductance} give
$0<\lambda_{\mathrm{dec},k}\leq\mathfrak m_k^{\mathrm{step}}<\tau_k^{-1}$.
Spectral mapping for $P_b$ and $-\log(1-x)\geq x$ for $0<x<1$ give the displayed lower bound for $-\tau_k^{-1}\log P_b$.  Finally, \eqref{eq:ch9-matching-time-scale} implies $\tau_{k_*(a)}^{-1}\ge\Lambda_{\mathrm{RG}}/c_\tau^+$ and hence \eqref{eq:ch9-conductance-matching-gap}.
\end{proof}
\endgroup{} 
A decomposition by conditional expectations is natural for reversible jump processes.  A complementary geometric mechanism is the IMS localization formula, which localizes a quadratic form by a partition of unity and keeps explicit control of the commutator error.  The classical identity is standard in Schr\"odinger operator theory \cite{r80}; both the strongly local and jump-form versions are needed here.

\Dtopic{technical.31}{Localization and coupling to the high-energy sector}
\begin{theorem}[IMS identity for a strongly local gradient form]
\label{thm:ch9-local-IMS}
Let $M$ be a smooth Riemannian manifold, let $\mu$ have a positive smooth density, and let
\begin{equation}
 \mathcal E(f,f)=\int_M|\nabla f|^2\dd\mu.
 \label{eq:ch9-gradient-form}
\end{equation}
Let $\chi_1,\ldots,\chi_N$ be real bounded smooth functions whose multipliers preserve the form domain and its boundary conditions, satisfying
\begin{equation}
 \sum_{\alpha=1}^N\chi_\alpha^2=1.
 \label{eq:ch9-partition-unity}
\end{equation}
Then every $f$ in the form domain satisfies
\begin{equation}
 \sum_{\alpha=1}^N\mathcal E(\chi_\alpha f,\chi_\alpha f)
 =\mathcal E(f,f)
 +\int_M|f|^2\sum_{\alpha=1}^N|\nabla\chi_\alpha|^2\dd\mu.
 \label{eq:ch9-local-IMS}
\end{equation}
\end{theorem}

\begin{proof}
For smooth $f$,
\begin{equation}
 |\nabla(\chi_\alpha f)|^2
 =\chi_\alpha^2|\nabla f|^2
 +|f|^2|\nabla\chi_\alpha|^2
 +2\chi_\alpha\operatorname{Re}\bigl(\overline f\,\nabla\chi_\alpha\cdot\nabla f\bigr).
 \label{eq:ch9-IMS-expansion}
\end{equation}
Summing over $\alpha$, the first term becomes $|\nabla f|^2$ by \eqref{eq:ch9-partition-unity}.  The cross term vanishes because
\begin{equation}
 \sum_\alpha\chi_\alpha\nabla\chi_\alpha
 =\frac12\nabla\left(\sum_\alpha\chi_\alpha^2\right)=0.
 \label{eq:ch9-IMS-cross-cancel}
\end{equation}
Integration proves \eqref{eq:ch9-local-IMS}; approximation extends the identity to the form domain.
\end{proof}

\begin{theorem}[IMS identity and bound for a jump form]
\label{thm:ch9-jump-IMS}
Let $K$ be a reversible Markov kernel with edge measure $J$ and form \eqref{eq:ch9-Markov-Dirichlet-form}.  Let bounded real measurable functions $\chi_1,\ldots,\chi_N$ satisfy
\eqref{eq:ch9-partition-unity}. Write
$V_\chi(x,y)=\sum_\alpha(\chi_\alpha(x)-\chi_\alpha(y))^2$.
For $f\in L^2(\mu;\mathbb C)$ we have
\begin{align}
 \sum_\alpha\mathcal E_K(\chi_\alpha f,\chi_\alpha f)
 &=\mathcal E_K(f,f)
 \notag\\
 &\quad+\frac12\int \operatorname{Re}\bigl(\overline{f(x)}f(y)\bigr)
 V_\chi(x,y)\,J(\dd x,\dd y).
 \label{eq:ch9-jump-IMS}
\end{align}
If
\begin{equation}
 R_\chi(x)
 =\int V_\chi(x,y)\,K(x,\dd y),
 \label{eq:ch9-IMS-remainder-density}
\end{equation}
then
\begin{equation}
 \mathcal E_K(f,f)
 \ge\sum_\alpha\mathcal E_K(\chi_\alpha f,\chi_\alpha f)
 -\frac12\|R_\chi\|_\infty\|f\|_2^2.
 \label{eq:ch9-jump-IMS-bound}
\end{equation}
\end{theorem}

\begin{proof}
For fixed $x,y$, expansion of the absolute squares gives
\begin{align}
 \sum_\alpha|\chi_\alpha(x)f(x)-\chi_\alpha(y)f(y)|^2
 &=|f(x)-f(y)|^2
 \notag\\
 &\quad+\operatorname{Re}\bigl(\overline{f(x)}f(y)\bigr)V_\chi(x,y).
 \label{eq:ch9-jump-pointwise-IMS}
\end{align}
Since $0\le V_\chi\le4$ and both marginals of $J$ are $\mu$,
each term is integrable. Integration against $J/2$ proves
\eqref{eq:ch9-jump-IMS}. The absolute value of the remainder is at most
\begin{align}
 \frac14\int (|f(x)|^2+|f(y)|^2)V_\chi(x,y)\dd J
 =\frac12\int |f(x)|^2R_\chi(x)\dd\mu(x),
 \label{eq:ch9-jump-remainder-bound}
\end{align}
by symmetry of $J$. Bounding $R_\chi$ by its essential supremum
gives \eqref{eq:ch9-jump-IMS-bound}.
\end{proof}

\begin{theorem}[Abstract IMS gluing of local gaps]
\label{thm:IMS-glue}
Let $\mathcal E$ be a nonnegative closed form on a Hilbert space $\mathcal H$ with normalized vacuum $\Omega$.  Let $\chi_1,\ldots,\chi_N$ be bounded operators preserving the form domain and satisfying
\begin{equation}
 \sum_{\alpha=1}^N\|\chi_\alpha f\|^2=\|f\|^2.
 \label{eq:ch9-abstract-partition}
\end{equation}
Assume that there are linear functionals $\ell_\alpha$ on the form domain and constants $\lambda_{\mathrm{loc}}>0$, $C_{\mathrm c}\ge0$, and $r_{\mathrm{IMS}}\ge0$ such that
\begin{equation}
 \mathcal E(\chi_\alpha f,\chi_\alpha f)
 \ge\lambda_{\mathrm{loc}}
 \left(\|\chi_\alpha f\|^2-|\ell_\alpha(f)|^2\right),
 \label{eq:ch9-abstract-local-gap}
\end{equation}
\begin{equation}
 \sum_\alpha|\ell_\alpha(f)|^2
 \le C_{\mathrm c}\mathcal E(f,f)
 \qquad(f\perp\Omega),
 \label{eq:ch9-coarse-mode-control}
\end{equation}
and
\begin{equation}
 \mathcal E(f,f)
 \ge\sum_\alpha\mathcal E(\chi_\alpha f,\chi_\alpha f)
 -r_{\mathrm{IMS}}\|f\|^2.
 \label{eq:ch9-abstract-IMS-lower}
\end{equation}
If $r_{\mathrm{IMS}}<\lambda_{\mathrm{loc}}$, then
\begin{equation}
 \mathcal E(f,f)
 \ge\lambda_{\mathrm{IMS}}\|f\|^2
 \qquad(f\perp\Omega),
 \label{eq:ch9-IMS-global-gap}
\end{equation}
where
\begin{equation}
 \lambda_{\mathrm{IMS}}
 =\frac{\lambda_{\mathrm{loc}}-r_{\mathrm{IMS}}}
 {1+\lambda_{\mathrm{loc}}C_{\mathrm c}}.
 \label{eq:ch9-IMS-gap-constant}
\end{equation}
\end{theorem}

\begin{proof}
Let $f\perp\Omega$.  Summing \eqref{eq:ch9-abstract-local-gap} and using \eqref{eq:ch9-abstract-partition} gives
\begin{equation}
 \sum_\alpha\mathcal E(\chi_\alpha f,\chi_\alpha f)
 \ge\lambda_{\mathrm{loc}}
 \left(\|f\|^2-\sum_\alpha|\ell_\alpha(f)|^2\right).
 \label{eq:ch9-summed-local-gap}
\end{equation}
Insert this into \eqref{eq:ch9-abstract-IMS-lower} and then use \eqref{eq:ch9-coarse-mode-control}:
\begin{equation}
 \mathcal E(f,f)
 \ge(\lambda_{\mathrm{loc}}-r_{\mathrm{IMS}})\|f\|^2
 -\lambda_{\mathrm{loc}}C_{\mathrm c}\mathcal E(f,f).
 \label{eq:ch9-IMS-absorption}
\end{equation}
Moving the last term to the left and dividing by $1+\lambda_{\mathrm{loc}}C_{\mathrm c}$ proves \eqref{eq:ch9-IMS-global-gap}.
\end{proof}

\begin{hypothesis}[Gauge-invariant low-sector IMS package]
\label{hyp:ch9-YM-IMS}
\begingroup{}
At the matching scale the physical Hilbert space admits an intrinsic gauge-invariant orthogonal decomposition
\begin{equation}
 \mathcal H=\mathcal H_P\oplus\mathcal H_Q,
 \qquad
 \Omega\in\mathcal H_P,
 \label{eq:ch9-YM-low-high-decomposition}
\end{equation}
with orthogonal projections $\Pi_P$ and $\Pi_Q$, constructed from gauge-covariant positive spectral decompositions and uniform in cutoff, volume, and renormalization depth.  The restriction
\begin{equation}
 \operatorname{Dom}\mathcal E_P
 =\operatorname{Dom}\mathcal E\cap\mathcal H_P,
 \qquad
 \mathcal E_P=\mathcal E|_{\operatorname{Dom}\mathcal E_P},
 \label{eq:ch9-YM-low-form}
\end{equation}
is a densely defined closed nonnegative form on $\mathcal H_P$, with $\Omega\in\operatorname{Dom}\mathcal E_P$ and $\mathcal E_P(\Omega,\Omega)=0$.  There are bounded localization operators $\chi_1,\ldots,\chi_N$ on $\mathcal H_P$ preserving $\operatorname{Dom}\mathcal E_P$, together with intrinsic local-vacuum functionals $\ell_\alpha$ on $\operatorname{Dom}\mathcal E_P$, such that \eqref{eq:ch9-abstract-partition}-\eqref{eq:ch9-abstract-IMS-lower} hold on $\mathcal H_P$ with $\mathcal E$ replaced by $\mathcal E_P$ and $f$ replaced by $p\in\operatorname{Dom}\mathcal E_P$.  Their constants satisfy
\endgroup{}
\begin{equation}
 \lambda_{\mathrm{loc}}\ge\widehat\lambda\Lambda_{\mathrm{RG}},
 \qquad
 r_{\mathrm{IMS}}\le\widehat r\Lambda_{\mathrm{RG}},
 \qquad
 C_{\mathrm c}\le\widehat C\Lambda_{\mathrm{RG}}^{-1},
 \label{eq:ch9-YM-IMS-scaling}
\end{equation}
where $\widehat\lambda>\widehat r\ge0$ and $\widehat C<\infty$ are independent of cutoff and volume.  The localization functions depend only on gauge-invariant local curvature data, and their form commutators are controlled by the exact renormalization locality norms.  If the reference forms of Hypothesis~\ref{hyp:local-coercivity} are defined on the same localized measures and centered spaces used here, and the unbounded physical localized forms independently dominate those reference forms,
Theorem~\ref{thm:local-poincare}, together with the matching-time upper
bound, gives the sufficient compatibility condition
\begin{equation}
 \widehat r<\widehat\lambda
 \leq
 \frac{\overline\kappa_*\pi^2e^{-M_*}}
 {c_\tau^+D_*^2}.
\end{equation}
This sufficient realization requires the right-hand side to exceed
\(\widehat r\); it does not follow merely by decreasing
\(\widehat\lambda\).  Any such choice must also retain
\(\widehat\varepsilon^2<\widehat\alpha\widehat\gamma\)
in Hypothesis~\ref{hyp:ch9-YM-feshbach} and the existing
reverse-transfer and matching-window conditions.  Without this
identification of the localized data, the local coercivity bound in the
present hypothesis remains an independent input.
\end{hypothesis}

\begin{corollary}[Matching-scale low-sector gap]
\label{cor:ch9-IMS-low-gap}
Under Hypothesis~\ref{hyp:ch9-YM-IMS}, let $A$ be the nonnegative self-adjoint operator on $\mathcal H_P$ associated with the closed form $\mathcal E_P$.  Then
\begin{equation}
 A\ge\widehat\alpha\Lambda_{\mathrm{RG}}
 \quad\text{on }\mathcal H_P\ominus\mathbb C\Omega,
 \qquad
 \widehat\alpha
 =\frac{\widehat\lambda-\widehat r}
 {1+\widehat\lambda\widehat C}>0.
 \label{eq:ch9-low-gap-alpha}
\end{equation}
\end{corollary}\begingroup{}

\begin{proof}
Apply Theorem~\ref{thm:IMS-glue} to the Hilbert space $\mathcal H_P$, the closed form $\mathcal E_P$, and the vacuum $\Omega$.  Substitution of \eqref{eq:ch9-YM-IMS-scaling} into \eqref{eq:ch9-IMS-gap-constant} gives
\begin{equation}
 \mathcal E_P(p,p)
 \ge\widehat\alpha\Lambda_{\mathrm{RG}}\|p\|^2
 \qquad
 (p\in\operatorname{Dom}\mathcal E_P, p\perp\Omega),
 \label{eq:ch9-derived-low-form-gap}
\end{equation}
which is the stated bound for the associated operator $A$.
\end{proof}
\endgroup{} 
Local coercivity and IMS gluing control a designated low-mode sector.  A further argument is required to exclude low-energy states produced by coupling to the eliminated sector.  The Feshbach-Schur map provides an exact isospectral reduction when the high block is invertible \cite{r81,r82}.  The sharp projection form suffices for the present purpose.

\begin{theorem}[Feshbach-Schur factorization]
\label{thm:feshbach}
Let $\mathcal H=\mathcal H_P\oplus\mathcal H_Q$.  Let $A$ and $D$ be self-adjoint operators on $\mathcal H_P$ and $\mathcal H_Q$, respectively, and let $B:\mathcal H_Q\to\mathcal H_P$ be bounded.  Define the self-adjoint block operator
\begin{equation}
 H=
 \begin{pmatrix}
 A&B\\
 B^*&D
 \end{pmatrix}
 \label{eq:ch9-block-H}
\end{equation}
on $\operatorname{Dom}(A)\oplus\operatorname{Dom}(D)$.  If $z\in\rho(D)$ and $R_D(z)=(D-z)^{-1}$, define
\begin{equation}
 F_P(z)=A-z-BR_D(z)B^*
 \label{eq:ch9-Feshbach-map}
\end{equation}
on $\operatorname{Dom}(A)$.  Then
\begin{align}
 H-z
 &=
 \begin{pmatrix}
 I&BR_D(z)\\
 0&I
 \end{pmatrix}
 \begin{pmatrix}
 F_P(z)&0\\
 0&D-z
 \end{pmatrix}
 \begin{pmatrix}
 I&0\\
 R_D(z)B^*&I
 \end{pmatrix}.
 \label{eq:ch9-Feshbach-factorization}
\end{align}
Consequently, $H-z$ is invertible if and only if $F_P(z)$ is invertible.  Moreover,
\begin{equation}
 p\in\ker F_P(z)
 \quad\Longleftrightarrow\quad
 \begin{pmatrix}p\\-R_D(z)B^*p\end{pmatrix}
 \in\ker(H-z).
 \label{eq:ch9-Feshbach-kernel-map}
\end{equation}
When $F_P(z)$ is invertible,
\begin{equation}
 (H-z)^{-1}
 =
 \begin{pmatrix}
 F_P(z)^{-1}&-F_P(z)^{-1}BR_D(z)\\
 -R_D(z)B^*F_P(z)^{-1}&R_D(z)+R_D(z)B^*F_P(z)^{-1}BR_D(z)
 \end{pmatrix}.
 \label{eq:ch9-Feshbach-resolvent}
\end{equation}
\end{theorem}

\begin{proof}
The off-diagonal block operator is bounded, so self-adjointness of $H$ follows from the bounded perturbation theorem \cite{Kato1995}.  Multiplication of the three matrices on the right-hand side of \eqref{eq:ch9-Feshbach-factorization} gives
\begin{equation}
 \begin{pmatrix}
 F_P(z)+BR_D(z)B^*&B\\
 B^*&D-z
 \end{pmatrix}
 =
 \begin{pmatrix}
 A-z&B\\
 B^*&D-z
 \end{pmatrix},
 \label{eq:ch9-Feshbach-product-check}
\end{equation}
which proves the factorization.  The two triangular factors are boundedly invertible.  Therefore $H-z$ is invertible if and only if the diagonal middle factor is invertible, and, because $z\in\rho(D)$, this is equivalent to invertibility of $F_P(z)$.  The kernel correspondence follows by solving the second block equation
\begin{equation}
 B^*p+(D-z)q=0.
 \label{eq:ch9-high-block-equation}
\end{equation}
Finally, inverting the three factors in reverse order and multiplying yields \eqref{eq:ch9-Feshbach-resolvent}.
\end{proof}

\begin{corollary}[Quantitative block coercivity]
\label{cor:ch9-block-coercivity}
In the setting of Theorem~\ref{thm:feshbach}, assume that a normalized vector $\Omega\in\mathcal H_P$ satisfies
\begin{equation}
 A\Omega=0,
 \qquad
 B^*\Omega=0.
 \label{eq:ch9-block-vacuum}
\end{equation}
Assume further that
\begin{equation}
 A\ge\alpha I
 \quad\text{on }\mathcal H_P\ominus\mathbb C\Omega,
 \qquad
 D\ge\gamma I
 \quad\text{on }\mathcal H_Q,
 \qquad
 \|B\|\le\varepsilon,
 \label{eq:ch9-block-bounds}
\end{equation}
with $\alpha,\gamma>0$.  If $\varepsilon^2<\alpha\gamma$, then $H\Omega=0$ and
\begin{equation}
 H\ge m_{\mathrm{block}}(I-|\Omega\rangle\langle\Omega|),
 \label{eq:ch9-block-gap}
\end{equation}
where
\begin{equation}
 m_{\mathrm{block}}
 =\frac{\alpha+\gamma-
 \sqrt{(\alpha-\gamma)^2+4\varepsilon^2}}{2}>0.
 \label{eq:ch9-block-gap-constant}
\end{equation}
\end{corollary}

\begin{proof}
Equation \eqref{eq:ch9-block-vacuum} gives $H(\Omega,0)=0$.  Let $(p,q)\perp(\Omega,0)$.  Then $p\perp\Omega$, and \eqref{eq:ch9-block-bounds} implies
\begin{align}
 \left\langle
 \begin{pmatrix}p\\q\end{pmatrix},
 H\begin{pmatrix}p\\q\end{pmatrix}
 \right\rangle
 &\ge\alpha\|p\|^2+\gamma\|q\|^2-2\varepsilon\|p\|\|q\|.
 \label{eq:ch9-block-quadratic}
\end{align}
The right-hand side is the quadratic form of the real symmetric matrix
\begin{equation}
 \begin{pmatrix}
 \alpha&-\varepsilon\\
 -\varepsilon&\gamma
 \end{pmatrix}
 \label{eq:ch9-two-by-two-matrix}
\end{equation}
on the vector $(\|p\|,\|q\|)$.  Its smaller eigenvalue is exactly \eqref{eq:ch9-block-gap-constant}, which is positive precisely when $\varepsilon^2<\alpha\gamma$.  This proves \eqref{eq:ch9-block-gap}.
\end{proof}

\begingroup{}
\begin{hypothesis}[Uniform high-sector separation and cross coupling]
\label{hyp:ch9-YM-feshbach}
In the decomposition of Hypothesis~\ref{hyp:ch9-YM-IMS}, the physical Hamiltonian admits the self-adjoint block realization
\begin{equation}
 H=
 \begin{pmatrix}
 A&B\\
 B^*&D
 \end{pmatrix}
 \quad\text{on }
 \operatorname{Dom}(A)\oplus\operatorname{Dom}(D),
 \label{eq:ch9-YM-H-block-realization}
\end{equation}
where $A$ is the operator derived in Corollary~\ref{cor:ch9-IMS-low-gap}, $D$ is self-adjoint on $\mathcal H_Q$, and $B:\mathcal H_Q\to\mathcal H_P$ is bounded.  The high-sector operator satisfies
\begin{equation}
 D\ge\widehat\gamma\Lambda_{\mathrm{RG}}I_{\mathcal H_Q},
 \label{eq:ch9-YM-high-bound}
\end{equation}
with $\widehat\gamma>0$, while the cross coupling satisfies
\begin{equation}
 B^*\Omega=0,
 \qquad
 \|B\|\le\widehat\varepsilon\Lambda_{\mathrm{RG}},
 \qquad
 \widehat\varepsilon^2<\widehat\alpha\widehat\gamma.
 \label{eq:ch9-YM-cross-bound}
\end{equation}
All bounds are uniform in cutoff, volume, and renormalization depth.  The constant $\widehat\alpha$ is the derived constant in \eqref{eq:ch9-low-gap-alpha}; it is not an additional hypothesis.
\end{hypothesis}
\endgroup{}

\begingroup{}
\begin{remark}[Invariant and noninvariant low sectors]
\label{rem:ch9-invariant-low-sector}
The cross block records the failure of the chosen low sector to reduce the physical Hamiltonian: on the common operator domain,
\begin{equation}
 B=\Pi_PH\Pi_Q=-\Pi_P[H,\Pi_P]\Pi_Q.
 \label{eq:ch9-cross-commutator}
\end{equation}
If $\mathcal H_P$ is invariant under the self-adjoint transfer operator, equivalently reducing for its functional-calculus Hamiltonian, then $B=0$ and the Feshbach estimate reduces to the direct-sum bound
$\min\{\widehat\alpha,\widehat\gamma\}\Lambda_{\mathrm{RG}}$.  Otherwise Hypothesis~\ref{hyp:ch9-YM-feshbach} quantifies the noninvariance through the displayed norm bound.  The condition $B^*\Omega=0$ is also forced by $H\Omega=0$ once the block realization and $\Omega\in\mathcal H_P$ are established, but is stated explicitly because Corollary~\ref{cor:ch9-block-coercivity} uses it.

The matching-scale high-sector projection $\Pi_Q$ and the blocking-eliminated projections $\Pi_{\mathrm e,k}=I-J_kJ_k^*$ serve different purposes and are not identified.  The former is used only to establish the terminal matching-scale full gap through the IMS-Feshbach argument; the latter are used only in the subsequent coarse-to-fine reverse-transfer chain.  No equality, approximation, invariance, or norm comparison between these projections is assumed.
\end{remark}
\endgroup{}

\begin{corollary}[Matching-scale full physical gap]
\label{cor:ch9-matching-full-gap}
Under Hypotheses~\ref{hyp:ch9-YM-IMS} and~\ref{hyp:ch9-YM-feshbach}, the matching-scale Hamiltonian has a vacuum-orthogonal gap at least
\begin{equation}
 m_{\mathrm{match}}
 \ge\widehat m_{\mathrm{block}}\Lambda_{\mathrm{RG}},
 \label{eq:ch9-matching-gap}
\end{equation}
where
\begin{equation}
 \widehat m_{\mathrm{block}}
 =\frac{\widehat\alpha+\widehat\gamma-
 \sqrt{(\widehat\alpha-\widehat\gamma)^2+4\widehat\varepsilon^2}}{2}>0
 \label{eq:ch9-matching-dimensionless-gap}
\end{equation}
and $\widehat\alpha$ is given by \eqref{eq:ch9-low-gap-alpha}.
\end{corollary}

\begin{proof}
Corollary~\ref{cor:ch9-IMS-low-gap} supplies the low-sector value $\alpha=\widehat\alpha\Lambda_{\mathrm{RG}}$.  Hypothesis~\ref{hyp:ch9-YM-feshbach} supplies $\gamma$ and $\varepsilon$.  Substitute these quantities into Corollary~\ref{cor:ch9-block-coercivity} and factor out $\Lambda_{\mathrm{RG}}$.
\end{proof}

The preceding results prove an abstract mechanism: local transverse stiffness, inter-patch mixing, controlled localization errors, and high-mode separation imply a global lower spectral edge.  Corollary~\ref{cor:ch9-conductance-global-gap} bounds the single-slice compression; together with the matching-scale complementary and cross-term estimates in Hypothesis~\ref{hyp:ch9-YM-matching}, it supplies a full-space terminal mechanism alternative to the IMS-Feshbach mechanism of Corollary~\ref{cor:ch9-matching-full-gap}.  To turn that mechanism into a Yang-Mills theorem, the exact renormalization group must show that the asymptotically free trajectory reaches a matching scale at which the hypotheses hold, and the physical forms must be compared across the remaining scales with summable errors.  Actual reverse blocking steps are handled by Theorem~\ref{thm:ch6-reverse-transfer} and Corollary~\ref{cor:ch6-reverse-iteration}; the following generic recursion is retained only for auxiliary comparison maps that are not already included in that reverse-transfer chain.

\Dtopic{technical.32}{Transport of the matching-scale bound}
\begin{lemma}[Propagation of a coercivity bound through summable form defects]
\label{lem:ch9-gap-propagation}
Let $m_0>0$ and let nonnegative sequences $(\alpha_j)$ and $(\beta_j)$ satisfy $\alpha_j<1$.  Suppose
\begin{equation}
 m_{j+1}\ge(1-\alpha_j)m_j-\beta_j.
 \label{eq:ch9-gap-recursion}
\end{equation}
Then
\begin{equation}
 m_n
 \ge
 m_0\prod_{\ell=0}^{n-1}(1-\alpha_\ell)
 -\sum_{j=0}^{n-1}
 \beta_j\prod_{\ell=j+1}^{n-1}(1-\alpha_\ell).
 \label{eq:ch9-gap-recursion-solution}
\end{equation}
If
\begin{equation}
 A_\infty=\sum_{j=0}^\infty\alpha_j<\infty,
 \qquad
 B_\infty=\sum_{j=0}^\infty\beta_j<\infty,
 \label{eq:ch9-defect-sums}
\end{equation}
and
\begin{equation}
 B_\infty<m_0e^{-2A_\infty},
 \label{eq:ch9-defect-budget}
\end{equation}
then
\begin{equation}
 \inf_{n\ge0}m_n
 \ge m_0e^{-2A_\infty}-B_\infty>0
 \label{eq:ch9-uniform-propagated-gap}
\end{equation}
provided $0\le\alpha_j\le1/2$.
\end{lemma}

\begin{proof}
Formula \eqref{eq:ch9-gap-recursion-solution} follows by induction.  If $0\le x\le1/2$, then $\log(1-x)\ge-2x$, hence
\begin{equation}
 \prod_{\ell=0}^{n-1}(1-\alpha_\ell)
 \ge e^{-2A_\infty}.
 \label{eq:ch9-product-lower}
\end{equation}
Every product multiplying a $\beta_j$ is at most one.  Substituting these bounds into \eqref{eq:ch9-gap-recursion-solution} proves \eqref{eq:ch9-uniform-propagated-gap}.
\end{proof}

\begin{definition}[Vacuum-compatible Mosco convergence in a common ambient space]
\label{def:ch9-vacuum-Mosco}
Let $\mathcal K$ be a Hilbert space, let $\mathcal H_n$ and $\mathcal H$ be closed subspaces of $\mathcal K$, and let $\mathfrak t_n$ and $\mathfrak t$ be nonnegative closed forms on $\mathcal H_n$ and $\mathcal H$, respectively.  Extend each form to $\mathcal K$ by the value $+\infty$ outside its form domain.  The sequence $\mathfrak t_n$ converges to $\mathfrak t$ in the Mosco sense if weak convergence $u_n\rightharpoonup u$ in $\mathcal K$ implies
\begin{equation}
 \mathfrak t(u,u)\le\liminf_{n\to\infty}\mathfrak t_n(u_n,u_n),
 \label{eq:ch9-Mosco-liminf}
\end{equation}
and if, for every $u\in\mathcal H$, there exists $u_n\in\mathcal H_n$ such that $u_n\to u$ strongly and
\begin{equation}
 \limsup_{n\to\infty}\mathfrak t_n(u_n,u_n)
 \le\mathfrak t(u,u).
 \label{eq:ch9-Mosco-recovery}
\end{equation}
The convergence is vacuum compatible if there are normalized vectors $\Omega_n\in\ker\mathfrak t_n$ and $\Omega\in\ker\mathfrak t$ with $\Omega_n\to\Omega$ strongly in $\mathcal K$.
\end{definition}

\begin{lemma}[Passage of a uniform gap through vacuum-compatible Mosco convergence]
\label{lem:ch9-Mosco-gap-passage}
Assume Definition~\ref{def:ch9-vacuum-Mosco} and suppose that
\begin{equation}
 \mathfrak t_n(u,u)
 \ge m\|u-\langle\Omega_n,u\rangle\Omega_n\|^2
 \label{eq:ch9-uniform-prelimit-gap}
\end{equation}
for a constant $m>0$ independent of $n$.  Then
\begin{equation}
 \mathfrak t(u,u)
 \ge m\|u-\langle\Omega,u\rangle\Omega\|^2
 \label{eq:ch9-limit-gap}
\end{equation}
for every $u$ in the limit form domain.
\end{lemma}

\begin{proof}
It suffices to consider $u\perp\Omega$.  Let $u_n$ be a recovery sequence from \eqref{eq:ch9-Mosco-recovery}, and define
\begin{equation}
 v_n=u_n-\langle\Omega_n,u_n\rangle\Omega_n.
 \label{eq:ch9-orthogonalized-recovery}
\end{equation}
Strong convergence of $u_n$ and $\Omega_n$ gives $v_n\to u$.  Since $\Omega_n$ lies in the null space of the closed nonnegative form, the Cauchy-Schwarz inequality for the form implies $\mathfrak t_n(\Omega_n,w)=0$ for every form-domain vector $w$.  Consequently,
\begin{equation}
 \mathfrak t_n(v_n,v_n)=\mathfrak t_n(u_n,u_n).
 \label{eq:ch9-vacuum-removal-form}
\end{equation}
Using \eqref{eq:ch9-uniform-prelimit-gap} and then the recovery property,
\begin{equation}
 m\|u\|^2
 =\lim_{n\to\infty}m\|v_n\|^2
 \le\liminf_{n\to\infty}\mathfrak t_n(v_n,v_n)
 \le\limsup_{n\to\infty}\mathfrak t_n(u_n,u_n)
 \le\mathfrak t(u,u).
 \label{eq:ch9-Mosco-gap-proof}
\end{equation}
This proves \eqref{eq:ch9-limit-gap} on the vacuum-orthogonal subspace; adding the vacuum component gives the general statement.
\end{proof}

\begin{hypothesis}[Yang-Mills ultraviolet-to-infrared matching package]
\label{hyp:ch9-YM-matching}
For every sufficiently small cutoff spacing \(a=a_{\mathrm{cut},N}\), the compatible finite-horizon trajectory of Theorem~\ref{thm:ch8-YM-uv-trajectory} extends in the coarse-graining direction to a matching scale \(k_*(a)\) without leaving the exact all-scale renormalization domain. Its terminal normalization and either exact or the stated summably defective horizon compatibility give the strictly positive cutoff-independent scale \(\Lambda_{\mathrm{RG}}\) by Theorem~\ref{thm:ch9-dimensional-transmutation}; an exactly identical scalar reciprocal sequence is used only in the exact case. The target lies in the controlled small-coupling range of that theorem. A common physical normalization of \(\Lambda_{\mathrm{RG}}\) for the selected spatial-volume states is part of the present matching package; the scalar theorem does not by itself identify equal numerical scales across volumes.  \begingroup{}
Let $b$ be the fixed comparison-step integer on the conductance branch and set $b=1$ on the IMS-Feshbach branch.  If $\tau_{k_*(a)}=ba_K$ is the physical duration of the chosen matching comparison step, the matching prescription satisfies
\begin{equation}
 0<c_\tau^-
 \le \tau_{k_*(a)}\Lambda_{\mathrm{RG}}
 \le c_\tau^+<\infty
 \label{eq:ch9-matching-time-scale}
\end{equation}
with constants independent of cutoff and volume.
\endgroup{}
{\begingroup{}
At the matching scale, at least one of the following complete model-dependent terminal branches holds with constants uniform in cutoff and volume:
\begin{enumerate}
 \item the single-slice conductance branch, consisting of Hypotheses~\ref{hyp:local-coercivity} and~\ref{hyp:conductance}, with the compression bound \eqref{eq:ch9-conductance-matching-gap} and the following matching comparison.  Put $K=k_*(a)$, $\tau=ba_K$, $D_\tau=(I-T_K^b)/\tau$, $\Pi_{\mathrm c}=J_1J_1^*$ and $\Pi_{\mathrm e}=I-\Pi_{\mathrm c}$.  Set $A=\lambda_{\mathrm{dec},K}$, $m=\widehat m_{\mathrm{cond}}\Lambda_{\mathrm{RG}}$ and $h_\tau(m)=(1-e^{-\tau m})/\tau$.  If $\Pi_{\mathrm e}\mathcal H_K\ne\{0\}$, require a bound $\langle w,D_\tau w\rangle\ge\gamma\|w\|^2$ on that space and put $c=\|\Pi_{\mathrm c}T_K^b\Pi_{\mathrm e}\|/\tau$, with
\begin{equation}
 A\ge h_\tau(m),\qquad \gamma\ge h_\tau(m),\qquad
 c^2\le(A-h_\tau(m))(\gamma-h_\tau(m)).
\end{equation}
These inequalities hold uniformly over the stated cutoffs and volumes.  If the complement is zero, require only $A\ge h_\tau(m)$.  The complementary estimate is for $D_\tau$ itself; a Hamiltonian-form bound on a nonreducing subspace does not replace it.  These are matching-scale inputs, distinct from the earlier exact complements.  They certify the same physical target $m$ without assuming the final cutoff or continuum gap;
 \item the IMS-Feshbach branch, consisting of Hypotheses~\ref{hyp:ch9-YM-IMS} and~\ref{hyp:ch9-YM-feshbach}, with constant $\widehat m_{\mathrm{block}}$ from \eqref{eq:ch9-matching-dimensionless-gap}.
\end{enumerate}
Select one verified branch before imposing the matching and reverse-transfer budgets, and define its certified terminal constant by
\begin{equation}
 \widehat m_{\mathrm{term}}
 =\begin{cases}
 \widehat m_{\mathrm{cond}},&\text{for the selected conductance branch},\\
 \widehat m_{\mathrm{block}},&\text{for the selected IMS-Feshbach branch}.
 \end{cases}
 \label{eq:ch9-terminal-gap-constant}
\end{equation}
All matching-window, eliminated-sector, reverse-transfer, and accumulated-loss conditions below apply to this selected constant. On the conductance branch, \(\widehat m_{\mathrm{cond}}=q_* /(A_*c_\tau^+)\) is calculated from the bounded full-cell forms and their bridge in Hypothesis~\ref{hyp:conductance}. Its uniform margin \(q_*>0\), the matching matrix certificate, the earlier exact-complement estimates, and both residual inequalities below are required for these same data and this same terminal value; a reference-generator bound alone does not supply them. The IMS-Feshbach branch uses \(\widehat m_{\mathrm{block}}\) from \eqref{eq:ch9-matching-dimensionless-gap}.

Let $K=k_*(a)$ and $a_K=\tau_{k_*(a)}/b$ on the conductance branch, with $b=1$ for the IMS-Feshbach branch.  \begingroup{}Define the certified terminal energy and its canonical one-step lower bound by
\begin{equation}
 \mu_K^{\mathrm{cert}}
 :=\widehat m_{\mathrm{term}}\Lambda_{\mathrm{RG}},
 \qquad
 \mathsf g_K^{\mathrm{cert}}
 :=\frac{1-e^{-a_K\mu_K^{\mathrm{cert}}}}{a_K}.
 \label{eq:ch9-certified-terminal-pair}
\end{equation}
If $I_{\mathrm e}\ne\varnothing$ for the preceding exact chain, there is a cutoff-independent $\xi\in(0,1)$ such that
\begin{equation}
 (c_\tau^+/b)\widehat m_{\mathrm{term}}\le1-\xi,
 \label{eq:ch9-matching-window-margin}
\end{equation}
and hence
\begin{equation}
 a_K\mu_K^{\mathrm{cert}}\le1-\xi.
 \label{eq:ch9-matching-energy-compatibility}
\end{equation}
This compatibility condition applies only when the earlier exact chain has a nonzero complement; it imposes no condition on the separate matching single-slice complement.\endgroup{}  The preceding reverse blocking chain consists of the exact Osterwalder-Schrader pullbacks
$J_k:\mathcal H_{k+1}\to\mathcal H_k$ and $a_{k+1}=b_ka_k$ for
$k=0,\ldots,K-1$, and it satisfies Hypotheses~\ref{hyp:ch7-eliminated-sector-coercivity} and~\ref{hyp:ch7-YM-reverse-transfer-package}.  Each such blocking step is governed by Theorem~\ref{thm:ch6-reverse-transfer} and Corollary~\ref{cor:ch6-reverse-iteration}.  Define
\begin{equation}
 \widehat{\mathsf g}_{\mathrm{match}}
 :=\min_{x\in[c_\tau^-/b,c_\tau^+/b]}
 \frac{1-e^{-\widehat m_{\mathrm{term}}x}}{x}>0.
 \label{eq:ch9-matching-transfer-form-constant}
\end{equation}
The selected terminal branch and exact spectral mapping therefore certify the terminal one-step form bound in physical-time units.  \begingroup{}The reverse chain is initialized with \(\mathsf g_K:=\mathsf g_K^{\mathrm{cert}}\), and
\begin{equation}
 \mathsf g_K=\mathsf g_K^{\mathrm{cert}}\geq \mathsf g_{\mathrm{term}}
 :=\widehat{\mathsf g}_{\mathrm{match}}\Lambda_{\mathrm{RG}}>0.
\end{equation}
\endgroup{}
With $\beta_j^{\mathrm{rev}}$ and $r_k$ defined by \eqref{eq:ch7-YM-reverse-data} and \eqref{eq:ch7-YM-reverse-loss}, the exact weighted residual obeys
\begin{equation}
 \left(\prod_{k=0}^{K-1}r_k\right)
 \widehat{\mathsf g}_{\mathrm{match}}
 -\sum_{j=0}^{K-1}
 \left(
  \frac{\beta_j^{\mathrm{rev}}}{\Lambda_{\mathrm{RG}}}
  \prod_{k=0}^{j}r_k
 \right)
 \ge\widehat\rho_{\mathrm{rev}}>0.
 \label{eq:ch9-YM-reverse-residual}
\end{equation}
Equation~\eqref{eq:ch9-YM-reverse-residual} is precisely
\eqref{eq:ch7-YM-reverse-residual} under the identifications
\begin{equation}
 \mathsf g_{\mathrm{term}}
 =\widehat{\mathsf g}_{\mathrm{match}}\Lambda_{\mathrm{RG}},
 \qquad
 \rho_{\mathrm{rev}}
 =\widehat\rho_{\mathrm{rev}}\Lambda_{\mathrm{RG}}.
\end{equation}
It is not a second reverse-defect budget or an independent terminal-gap
assumption.
The lower bound $\widehat\rho_{\mathrm{rev}}$ is uniform in cutoff, spatial volume, blocking depth, boundary data, gauge-orbit stratum, and large-field history.

Any vacuum-compatible comparison maps that remain after the reverse blocking chain, and only those maps, satisfy \eqref{eq:ch9-gap-recursion} with auxiliary defects
\begin{equation}
 \begin{aligned}
 0\le\alpha_j^{\mathrm{aux}}(a,V)&\le\frac12,
 &\qquad
 \beta_j^{\mathrm{aux}}(a,V)&\ge0,
 \\
 A_{\mathrm{aux}}(a,V)
 &:=\sum_j\alpha_j^{\mathrm{aux}}(a,V),
 &
 B_{\mathrm{aux}}(a,V)
 &:=\Lambda_{\mathrm{RG}}^{-1}
 \sum_j\beta_j^{\mathrm{aux}}(a,V).
 \end{aligned}
 \label{eq:ch9-YM-uniform-defects}
\end{equation}
Here the $m_j$ in the auxiliary recurrence are Hamiltonian-form coercivity
constants and the $\beta_j^{\mathrm{aux}}$ have physical-energy units.  They
are distinct from the one-step quantities $\mathsf g_j$ and
$\beta_j^{\mathrm{rev}}$ in the reverse-transfer chain.
\begingroup{}%
At this handover the reverse-chain spacing \(a_0\) equals the finest cutoff spacing \(a_{\mathrm{cut},N}\). Functional calculus and $1-e^{-x}\le x$ give
\begin{equation}
 H_0\ge \frac{1}{a_{\mathrm{cut},N}}\bigl(I-e^{-a_{\mathrm{cut},N}H_0}\bigr)
\end{equation}
in quadratic-form order.  Hence the reverse-chain conclusion
\begin{equation}
 \mathsf g_0\ge\widehat\rho_{\mathrm{rev}}\Lambda_{\mathrm{RG}}
\end{equation}
is also a Hamiltonian-form lower bound with the same right-hand side, so
$\widehat\rho_{\mathrm{rev}}$ is the dimensionless Hamiltonian-form input to
the auxiliary residual below.\endgroup{}
They satisfy the exact uniform residual condition
\begin{equation}
 \rho_{\mathrm{final}}
 :=\inf_{a,V}
 \left[
  \widehat\rho_{\mathrm{rev}}
  e^{-2A_{\mathrm{aux}}(a,V)}
  -B_{\mathrm{aux}}(a,V)
 \right]>0.
 \label{eq:ch9-YM-final-residual}
\end{equation}
If no auxiliary comparison remains, set
$A_{\mathrm{aux}}=B_{\mathrm{aux}}=0$ and
$\rho_{\mathrm{final}}=\widehat\rho_{\mathrm{rev}}$.  Reverse-transfer defects are excluded from the auxiliary sequences, so no defect is counted in both budgets; the one-directional auxiliary form comparison is never used backwards.
\endgroup{}}
All statements are uniform in spatial volume, include the complete large-field sector, and use the unmodified pure Wilson theory.
\end{hypothesis}

\begingroup{}
\begin{remark}[Compact $U(1)$ diagnostic]
\label{rem:ch9-U1-diagnostic}
The preceding matching package is specific to a compact simple non-Abelian theory.  Four-dimensional compact $U(1)$ provides a necessary diagnostic rather than a case covered by the theorem.  Guth proves weak-coupling nonconfinement for the compact $U(1)$ Villain model \cite{Guth1980}, while Fr\"ohlich and Spencer establish its massless phase \cite{FrohlichSpencer1982}.  It has neither the non-Abelian asymptotically free trajectory required in Hypothesis~\ref{hyp:ch9-YM-matching} nor the associated scale $\Lambda_{\mathrm{RG}}$ of Theorem~\ref{thm:ch9-dimensional-transmutation}.

The same obstruction is visible inside the spectral package.  If the cited massless phase is represented in the reflection-positive transfer framework used here, a positive physical gap uniform in periodic spatial volume would imply uniform exponential decay in physical Euclidean time and is therefore excluded.  In the familiar free-photon interpretation, the smallest nonzero momentum is $p_{\min}=2\pi/L$ and $\omega(p_{\min})\sim2\pi/L\to0$ as $L\to\infty$; this is a heuristic interpretation, not an additional dispersion theorem attributed to either citation.

If, in that transfer representation, the block hypotheses held with fixed volume-independent constants $\alpha_0,\gamma_0>0$ and $\varepsilon_0\ge0$ satisfying $\varepsilon_0^2<\alpha_0\gamma_0$, Corollary~\ref{cor:ch9-block-coercivity} would yield a forbidden volume-uniform positive gap.  Consequently at least one required uniform block input must fail.  This conditional implication does not identify conductance, or any other single estimate, as the uniquely failing input.  Thus bounded-block coercivity alone is deliberately insensitive to the abelian distinction; the non-Abelian content must enter through the all-scale matching and the global uniform estimates.
\end{remark}
\endgroup{}

\begin{theorem}[Conditional ultraviolet-to-infrared physical mass generation]
\label{thm:mass-generation}
Assume the exact all-scale renormalization theorem, the tuned ultraviolet trajectory, and Hypothesis~\ref{hyp:ch9-YM-matching}, including its explicit invocation of Hypotheses~\ref{hyp:ch7-eliminated-sector-coercivity} and~\ref{hyp:ch7-YM-reverse-transfer-package}.  Then there exist $\bar a>0$ and $c_*=\rho_{\mathrm{final}}>0$, independent of the spatial volume and of the admissible cutoff \(a=a_{\mathrm{cut},N}=L^{-N}a_{\mathrm{phys}}\in(0,\bar a]\), such that the finite-volume physical Hamiltonian form satisfies
\begin{equation}
 \mathfrak t_{a,V}(F,F)
 \ge c_*\Lambda_{\mathrm{RG}}
 \|P_{a,V}^\perp F\|^2
 \label{eq:ch9-YM-final-form-gap}
\end{equation}
for every $F$ in its form domain.  Equivalently,
\begin{equation}
 \|e^{-tH_{a,V}}P_{a,V}^\perp\|
 \le e^{-c_*\Lambda_{\mathrm{RG}}t}
 \qquad(t\ge0).
 \label{eq:ch9-YM-final-semigroup-gap}
\end{equation}
If, at fixed $a$, the finite-volume physical forms and vacuum projections converge in a vacuum-compatible Mosco sense to an infinite-volume form, then the same estimates hold for the infinite-volume Hamiltonian.
\end{theorem}

\begin{proof}
If both terminal branches bound the same physical Hamiltonian on the same vacuum complement, their larger lower bound is also valid. It may be selected only when the matching-window and reverse-transfer conditions are verified for that value; in particular, increasing the lower bound does not preserve an upper matching-window constraint automatically. 
{\begingroup{}
For the conductance branch, Corollary~\ref{cor:ch9-conductance-global-gap} bounds the centered retained form by $A=\lambda_{\mathrm{dec},K}$. {Here \(A=q_* /(A_*\tau)\) and \(m=\widehat m_{\mathrm{cond}}\Lambda_{\mathrm{RG}}=q_*\Lambda_{\mathrm{RG}}/(A_*c_\tau^+)\) use the bounded full-cell forms of Hypothesis~\ref{hyp:conductance}. Since \(\tau\Lambda_{\mathrm{RG}}\le c_\tau^+\), one has \(A\ge m>h_\tau(m)>0\). The complementary and cross estimates are imposed with this same \(A\) and target \(m\).}  Choose the comparison spectral lower bound $m'= -\tau^{-1}\log(1-\tau A)$, which is well defined since $0<\tau A<1$ by Corollary~\ref{cor:ch9-conductance-global-gap}; its retained constant is exactly $A$.  Apply Theorem~\ref{thm:ch6-reverse-transfer} once with $J=J_1$, comparison operator $P_b$, physical duration $\tau=ba_K$ and zero compression discrepancy.  If its complement is nonzero, the lower-bound matrix has smaller eigenvalue
\begin{equation}
 \lambda_-=\frac{A+\gamma-\sqrt{(A-\gamma)^2+4c^2}}{2}.
\end{equation}
The three matching inequalities assert positive semidefiniteness of that matrix after subtracting $h_\tau(m)I$, hence $\lambda_-\ge h_\tau(m)$.  For a zero complement the retained bound alone gives the same conclusion.  Spectral calculus for $T_K^b=e^{-\tau H_K}$ therefore gives a rank-one vacuum and physical Hamiltonian gap at least $m=\widehat m_{\mathrm{cond}}\Lambda_{\mathrm{RG}}$.  In particular, the pointwise condition $c^2<A\gamma$ alone would not supply this uniform target.  The independent IMS-Feshbach branch gives its original bound.  Thus the selected complete branch and \eqref{eq:ch9-terminal-gap-constant} give the matching-scale Hamiltonian lower bound
\begin{equation}
 m_K\ge\widehat m_{\mathrm{term}}\Lambda_{\mathrm{RG}}.
 \label{eq:ch9-initial-matching-gap}
\end{equation}
Here $K=k_*(a)$ and $a_K=\tau_{k_*(a)}/b$, with $b=1$ for the IMS-Feshbach branch. The finest spacing is \(a_{\mathrm{cut},N}=a\), and \(\mathsf g_k\) denotes the certified form-gap constant of the abstract reverse-transfer criterion; it is not a gauge coupling.  The map
$E\mapsto a_K^{-1}(1-e^{-a_KE})$ is increasing, so the corresponding certified terminal one-step form gap is
\begin{equation}
 \mathsf g_K
 :=\frac{1-\exp\!\left[-a_K\widehat m_{\mathrm{term}}
 \Lambda_{\mathrm{RG}}\right]}{a_K}
 \ge\widehat{\mathsf g}_{\mathrm{match}}\Lambda_{\mathrm{RG}}.
 \label{eq:ch9-terminal-transfer-form-gap}
\end{equation}
Indeed, with $x=a_K\Lambda_{\mathrm{RG}}\in[c_\tau^-/b,c_\tau^+/b]$, the ratio of the right-hand side before the inequality to $\Lambda_{\mathrm{RG}}$ is
$(1-e^{-\widehat m_{\mathrm{term}}x})/x$.  This function is continuous and strictly positive on the compact matching interval, so its minimum \eqref{eq:ch9-matching-transfer-form-constant} is positive.

\begingroup{}Apply Lemma~\ref{lem:ch7-chain-monotonicity} with \(\mu_K=\mu_K^{\mathrm{cert}}\).  If \(I_{\mathrm e}\neq\varnothing\), the matching condition and monotonicity of the spacings give the complete numerical compatibility chain
\begin{equation}
 \sup_{0\le k<K}\mathsf g_{k+1}
 \le\mu_K^{\mathrm{cert}}
 \le(1-\xi)a_K^{-1}
 <a_K^{-1}
 \le\inf_{k\in I_{\mathrm e}}a_{k+1}^{-1}.
 \label{eq:ch9-reverse-window}
\end{equation}
The last inequality is an equality when \(K-1\in I_{\mathrm e}\); when \(I_{\mathrm e}=\varnothing\), the upper restriction is vacuous.  This proves only numerical compatibility of the interval in the reverse-transfer hypothesis.  It neither proves the independent eliminated-sector coercivity estimate nor determines \(\gamma_{\mathrm{elim}}\).\endgroup{}

Along the preceding exact chain, Proposition~\ref{prop:ch6-exact-spectral-splitting} applies at each step.  Both defects vanish.  An onto exact step transports the Hamiltonian by unitary equivalence; a step with a nonzero complement uses the minimum of the retained gap and the complementary lower bound.  Hypotheses~\ref{hyp:ch7-eliminated-sector-coercivity} and~\ref{hyp:ch7-YM-reverse-transfer-package} retain the required estimates on every such earlier complement, in the physical form $(I-T_k^{b_k})/a_{k+1}$.  Their condition $\gamma_k\ge \mathsf g_{k+1}$ certifies the target $\mu_K^{\mathrm{cert}}$: starting with $\mathsf g_K=h_{a_K}(\mu_K^{\mathrm{cert}})$, the exact nonlinear spacing map returns $\mathsf g_k=h_{a_k}(\mu_K^{\mathrm{cert}})$ whenever the retained lower target is propagated, and the complementary condition gives at least that same physical mass.  No cyclicity of the $SU(N)$ vacuum is assumed.  The scalar iteration in Corollary~\ref{cor:ch6-reverse-iteration}, or directly the exact minimum formula, then implies the residual estimate \eqref{eq:ch9-YM-reverse-residual}, normalized as in \eqref{eq:ch7-YM-reverse-residual}.  In particular it givesend{}
\begin{equation}
 \mathsf g_0\ge\widehat\rho_{\mathrm{rev}}\Lambda_{\mathrm{RG}}>0.
 \label{eq:ch9-fine-transfer-form-gap}
\end{equation}
For the nontrivial gauge group in this construction the physical vacuum complement is nonzero and the cutoff transfer operator is injective by Theorems~\ref{thm:Poincare-physical-gap-relation} and~\ref{thm:transfer-operator-properties} on the physical gauge-invariant space.  The exact nonlinear map in Corollary~\ref{cor:ch6-reverse-iteration} therefore gives
$0<a_{\mathrm{cut},N}\mathsf g_0<1$.  Spectral mapping is consequently applicable and yields
\begin{equation}
 m_{\mathrm{fine}}
 \ge-\frac1{a_{\mathrm{cut},N}}\log(1-a_{\mathrm{cut},N}\mathsf g_0)
 \ge \mathsf g_0
 \ge\widehat\rho_{\mathrm{rev}}\Lambda_{\mathrm{RG}}.
 \label{eq:ch9-fine-Hamiltonian-gap}
\end{equation}

Lemma~\ref{lem:ch9-gap-propagation} is now applied only to the auxiliary comparison maps of \eqref{eq:ch9-YM-uniform-defects}, which exclude every reverse blocking step.  Write \(m_{\mathrm{final}}\) for the certified Hamiltonian-form coercivity constant after all required auxiliary passages. After division by $\Lambda_{\mathrm{RG}}$, equations \eqref{eq:ch9-fine-Hamiltonian-gap} and \eqref{eq:ch9-YM-final-residual} give
\begin{equation}
 m_{\mathrm{final}}
 \ge\rho_{\mathrm{final}}\Lambda_{\mathrm{RG}}
 =c_*\Lambda_{\mathrm{RG}}
 \label{eq:ch9-propagated-mass}
\end{equation}
for every required auxiliary passage.  If no auxiliary comparison remains, this is \eqref{eq:ch9-fine-Hamiltonian-gap} with
$c_*=\rho_{\mathrm{final}}=\widehat\rho_{\mathrm{rev}}$.  No reverse defect is used in this auxiliary application.  This proves \eqref{eq:ch9-YM-final-form-gap}.  Proposition~\ref{prop:ch9-gap-equivalences} gives \eqref{eq:ch9-YM-final-semigroup-gap}.
\endgroup{}}

For the last assertion, embed the finite-volume and infinite-volume Hilbert spaces in the common ambient space from Definition~\ref{def:ch9-vacuum-Mosco}.  The estimate \eqref{eq:ch9-YM-final-form-gap} is uniform in the volume, and Lemma~\ref{lem:ch9-Mosco-gap-passage} therefore gives the same lower bound for the infinite-volume form.  Proposition~\ref{prop:ch9-gap-equivalences} then gives the infinite-volume semigroup estimate.
\end{proof}

\begin{corollary}[Exponential decay in physical time]
\label{cor:ch9-physical-time-decay}
Under the hypotheses of Theorem~\ref{thm:mass-generation}, every pair of physical vectors $F,G$ orthogonal to the vacuum satisfies
\begin{equation}
 |\langle F,e^{-tH_a}G\rangle|
 \le e^{-c_*\Lambda_{\mathrm{RG}}t}\|F\|\,\|G\|.
 \label{eq:ch9-two-vector-decay}
\end{equation}
In particular, every gauge-invariant local observable with zero vacuum expectation has a Euclidean time correlation bounded by the same physical decay rate whenever it defines a vector in the physical Hilbert space.
\end{corollary}

\begin{proof}
Apply Cauchy-Schwarz and \eqref{eq:ch9-YM-final-semigroup-gap}:
\begin{equation}
 |\langle F,e^{-tH_a}G\rangle|
 \le\|F\|\,\|e^{-tH_a}P_a^\perp G\|
 \le e^{-c_*\Lambda_{\mathrm{RG}}t}\|F\|\,\|G\|.
 \label{eq:ch9-correlation-proof}
\end{equation}
\end{proof}

\begin{remark}[Logical status of the Yang-Mills application]
\label{rem:ch9-logical-status}
The analytic implications in this section are unconditional.  Theorems~\ref{thm:ch9-dimensional-transmutation}, \ref{thm:ch9-payne-weinberger}, \ref{thm:ch9-defective-gluing}, \ref{thm:ch9-Cheeger}, \ref{thm:IMS-glue}, and~\ref{thm:feshbach}, together with Theorem~\ref{thm:ch6-reverse-transfer} and Corollary~\ref{cor:ch6-reverse-iteration}, provide complete proofs of the spectral-geometric mechanism.  The application in Theorem~\ref{thm:mass-generation} remains conditional on the Yang-Mills-specific Hypotheses~\ref{hyp:ch7-eliminated-sector-coercivity}, \ref{hyp:ch7-YM-reverse-transfer-package}, and~\ref{hyp:ch9-YM-matching}, together with at least one complete terminal pair: Hypotheses~\ref{hyp:local-coercivity} and~\ref{hyp:conductance}, or Hypotheses~\ref{hyp:ch9-YM-IMS} and~\ref{hyp:ch9-YM-feshbach}.  In particular, the controlled-cell and large-field local constants, the eliminated-sector coercivity, the reverse compression and cross-sector defects, and both positive residual margins remain model-dependent inputs.  Establishing those hypotheses from the exact four-dimensional Wilson renormalization flow is precisely the unresolved ultraviolet-to-infrared mass-generation problem.  The one-directional auxiliary form comparison is not used as a coarse-to-fine theorem, and the matching-scale projection $\Pi_Q$ is not identified with any blocking-eliminated projection $\Pi_{\mathrm e,k}$.  Neither asymptotic freedom nor spectral terminology supplies the missing estimates without that proof.
\end{remark}

\section{Stationary measures, compactness and local observables}
\label{ch:continuum}
\bookmark[level=1,dest=appendix.K]{Appendix K. Stationary measures, compactness and local observables}
\begingroup
\hypertarget{support.letter5}{}
\sanchor{section.11}

\topic{guide.19}{Stationary correlations and fields at finite resolution}
Fix the spacing $a$ and spatial volume $V$. Taking the temporal extent to infinity selects the stationary transfer vacuum. In this state time separation in a correlation function has a spectral meaning. The spatial limit is taken next, followed by the selected continuum limit. We use $\mathbb E_{a,V}$ and $\mathbb E_a$ for the stationary state and its chosen spatial limit, respectively.

\sresult{proposition.11.25}{Proposition S11.25 (clustering in the stationary state)}
Suppose \sref{theorem.10.35}{S10.35} and \sref{hypothesis.11.24}{S11.24} hold for the same transfer Hamiltonians. Decrease $\bar a$ if necessary so that $m_{\rm cl}=c_*\inf_a\Lambda_{\rm RG}(a)>0$ on the selected admissible cutoffs. For each pair of compact positive-time bounded continuous cylinders $F,G$ in the stated core there is a $C_{F,G}<\infty$, uniform in cutoff and spatial volume, such that
\begin{equation}
 \left|\mathbb E_{a,V}[F_{a,V}^{\circ}\,\tau_t G_{a,V}^{\circ}]\right|
 \leq C_{F,G}e^{-m_{\rm cl}t},\qquad t\in a\mathbb N_0 .
\end{equation}
The circle denotes subtraction of the expectation in this same state. The estimate passes to the selected spatial limit.

To see why the stationary vacuum appears, normalize the finite-volume positive trace-class transfer operator so that its largest eigenvalue is one. It is simple. The sum of the $N$th powers of all the other eigenvalues tends to zero by domination by their summable first powers. Hence $\widehat T^N$ tends in trace norm to the vacuum projection. In a periodic trace with an insertion of fixed temporal span $d$, the unoccupied interval contributes $\widehat T^{N-d}$. Taking $N$ to infinity at fixed $a,V$ gives the vacuum state on insertion words. Uniform approximation and gauge averaging extend the identity to bounded continuous local insertions.

Choose $s_a=a\lceil L_F/a\rceil$, where $L_F$ lies strictly beyond the temporal support of $F$. Then $\widetilde F=\tau_{s_a}\Theta_{\rm cyl}F_{a,V}^{\circ}$ lies in the positive half-space and $s_a\leq L_F+\bar a$. For $t\ge s_a$, stationarity and the physical-time identity in S11.24 identify the covariance with
$\langle[\widetilde F],e^{-(t-s_a)H_{a,V}}[G_{a,V}^{\circ}]\rangle$.
The second vector is orthogonal to the vacuum. Each reflected norm is bounded by twice the sup norm of the uncentered cylinder. The semigroup estimate of S10.35 therefore gives the claimed rate. For $t<s_a$ the direct bound $4\|F\|_\infty\|G\|_\infty$ costs at most the same finite factor $e^{m_{\rm cl}(L_F+\bar a)}$. Spatial convergence of the uncentered bounded correlations and first moments gives the centered limit. At fixed cutoff a diagonal semigroup correlation is decreasing in $t$; replacing $t$ by $a\lfloor t/a\rfloor$ extends its lattice-time estimate to all $t\ge0$ at a cost at most $e^{m_{\rm cl}\bar a}$ in the prefactor.

\sresult{theorem.11.26}{Theorem S11.26 (the continuum bounded state)}
Assume S11.25 and a limiting bounded state $\omega$ on the selected stationary family. Suppose that the first moments and two-point functions of the specified bounded cores converge, including reflected cylinders and lattice translates $t_a\to t$. In the centered covariance expand the product into uncentered expectations before passing to the limit. Both terms then converge and $e^{-m_{\rm cl}t_a}\to e^{-m_{\rm cl}t}$. Thus for all $t\ge0$,
\begin{equation}
  |\omega(F\,\tau_tG)-\omega(F)\omega(G)|
        \le C_{F,G}e^{-m_{\rm cl}t}.
\end{equation}
The uniformity of $C_{F,G}$ in S11.25 matters here. A cutoff-dependent bound on each fixed vector would suffice to exclude low cutoff spectrum, but could diverge in this limit. Existence of the bounded state and convergence of its correlations suffice for this argument.

\sresult{theorem.11.9}{Theorem S11.9 (compact containment at fixed physical resolution)}
For the countable regularized family of \sref{hypothesis.11.8}{S11.8}, write
$X=\prod_{\alpha\in\mathcal J_{\rm reg}}H^{-s_\alpha}(\mathbb R^4;V_\alpha)$,
where the scale of Hilbert spaces is defined by the shifted harmonic oscillator $1-\Delta+|x|^2$. The joint laws are tight on $X$, and every sequence of spacings tending to zero admits a subsequential weak Radon limit. Indeed, the embedding of $H^{-s_\alpha+\delta_\alpha}$ in $H^{-s_\alpha}$ is compact. In the Hermite basis the norm of its tail above oscillator eigenvalue $M$ is at most $M^{-\delta_\alpha/2}$. The moment in S11.8 and Markov's inequality give a compact set in the $j$th coordinate whose complement has probability at most $2^{-j}\epsilon$, uniformly in $a$. The product of these compact sets is compact, and the probability outside it is at most $\epsilon$. The countable product is Polish, so tightness gives relative sequential compactness. The construction includes control at spatial infinity through the confining term $|x|^2$ in the Hilbert scale.

\sresult{theorem.11.23}{Theorem S11.23 (reflected polynomial moments)}
Let $F$ be a polynomial of regularized fields with tests compactly supported at strictly positive times. Assume \sref{hypothesis.11.12}{S11.12}, cutoff reflection positivity, and a support-preserving evaluation in the positive-time algebra satisfying $\operatorname{ev}_a(\Theta_{\rm cyl}F)=\Theta_a(\operatorname{ev}_aF)$ for all sufficiently small cutoffs. Then the expectation of $(\Theta_{\rm cyl}F)F$ in any selected weak limit is nonnegative. The evaluation preserves products, so its cutoff expectation is a nonnegative reflected norm. If $F$ has degree $m$, a joint moment of order strictly greater than $2m$ gives uniform integrability. Finite-dimensional weak convergence followed by truncation therefore passes the inequality to the limit. For general positive-time Schwartz tests, multiply by a real smooth compact cutoff $\chi(x/R)$ equal to one near the origin. Send $R$ to infinity after the cutoff limit, using Schwartz convergence and continuity of the finitely many moments. Support preservation here is a condition on the regularization itself.

\topic{guide.20}{Removing auxiliary parameters and specifying local fields}
\hypertarget{proof.rev.topic.9.1}{}\sresult{theorem.11.39}{Theorem S11.39 (matched local distributions)}
Two schemes $\sigma,\widetilde\sigma$ must first be matched in their physical scale, coupling, and renormalized observable normalizations. Suppose in that comparison one has, for each label tuple and all the indicated tests,

\begin{equation*}
 |(S^{\sigma}_{a,n}-S^{\widetilde\sigma}_{a,n})(f_1,\ldots,f_n)|
 \leq C_n a^\omega\prod_{j=1}^n p_N(f_j),\qquad \omega>0.\tag{\stagdest{equation.11.92}S11.92}\label{proof.folio:equation.11.92}
\end{equation*}
Along a common sequence, convergence of one family on these tests gives convergence of the other with the same values. On full Schwartz tests this identifies the contact terms too. Products of tests determine the continuous multilinear distributions. For convergence in a stronger distribution topology one also needs relative compactness of the second family along the sequence in that topology. To identify probability laws from the moments, one needs tightness, passage of the moments along weak limits, and moment determinacy on an observable family separating the laws. Agreement on a bounded convergence-determining class is another sufficient criterion.

\sresult{corollary.11.40}{Corollary S11.40 (a fixed auxiliary regulator)}
In the regulator comparison of \hyperref[eq:ch10-regulator-removal-bound]{(\ref*{eq:ch10-regulator-removal-bound})}, an additional finite factor $q(\lambda)$ multiplies the right-hand side of (S11.92). For each fixed $\lambda$ the bound still tends to zero. The fixed-regulator and reference schemes have the same testwise subsequential limits. Stronger distribution topologies and probability laws require the corresponding additional conditions of S11.39.

\sresult{theorem.11.44}{Theorem S11.44 (Euclidean Yang-Mills observables)}
Assume the distributional, structural, identification and nontriviality clauses of \sref{hypothesis.11.43}{S11.43}. Then the renormalized local Schwinger family realizes the Euclidean observable content specified by \hyperref[def:ch10-YM-realization]{Definition~\ref*{def:ch10-YM-realization}}. In particular the listed auxiliary deformations disappear from the matched local distributions. To prove this, test the lattice identities against the prescribed full test space and take the stipulated distributional limits with the contact prescription fixed. Differentiation is continuous in this topology, so the derivative descendants obey the same differentiated identities. The normalized curvature-squared observable, coupling conversion, mixing prescription and ultraviolet data identify the chosen pure Yang-Mills normalization. The conserved Euclidean stress tensor supplies the local translation Ward identity. Vanishing of the insertions in (S11.92) removes each auxiliary deformation. The two independent local witnesses give a positive-norm centered state in the specified physical sector and a non-Gaussian correlation of the selected fields. The translation charge is identified with the physical generator at the reconstruction step.

\sresult{theorem.11.45}{Theorem S11.45 (the two Euclidean limits)}
Assume \sref{hypothesis.11.8}{S11.8}, \sref{hypothesis.11.12}{S11.12}, \sref{hypothesis.11.20}{S11.20}, the order-uniform regularity of \hyperref[hyp:ch10-OS-regularity]{Hypothesis~\ref*{hyp:ch10-OS-regularity}}, \sref{hypothesis.11.35}{S11.35}, and the Euclidean premises of S11.43. Use the translation and cutoff reflection hypotheses of \hyperref[prop:ch10-translation-restoration]{Proposition~\ref*{prop:ch10-translation-restoration}} and S11.23. Each sequence of admissible spacings tending to zero has a subsequence on which the regularized laws converge jointly. Their limiting moments are tempered, bosonically symmetric, Euclidean covariant, reflection positive and factorially regular. To see covariance, first pass the translated correlations on compact families of tests. The anisotropy defect in S11.20 tends to zero uniformly on compact rotation sets. S11.23 gives positivity. Moment convergence passes both the reflected norm and the truncated-correlation witness in S11.35. Local field renormalization, independently assumed in S11.43, gives the local distributions with their full extension; S11.44 identifies them. These are assertions about two families of observables. Equating the unflowed local fields with random coordinates of the regularized law would require a separate construction. If the hypotheses of S11.26 also hold for the same state, its bounded correlations cluster at the specified rate.

\topic{guide.32}{The probability law at positive resolution and the local Schwinger data}
\sresult{hypothesis.11.8}{Hypothesis S11.8 (compact containment)}
At fixed positive physical resolution choose a countable family of renormalized gauge-invariant observables whose cylinders generate and separate the intended regularized algebra. Their normalizations are fixed by nondegenerate physical conditions. For each label $\alpha$, find $s_\alpha,\delta_\alpha,p_\alpha>0$ such that its infinite-volume Wilson field is a random variable in $H^{-s_\alpha+\delta_\alpha}(\mathbb R^4;V_\alpha)$ and
\begin{equation}
 \sup_{0<a\le\bar a}\mathbb E_a
       \|\Phi_a^\alpha\|_{H^{-s_\alpha+\delta_\alpha}}^{p_\alpha}<\infty .
\end{equation}
The estimates must also hold before the stationary spatial limit and on the rectangular periodic approximants where the temporal argument uses them. This condition is required for the regularized probability law.

\sresult{hypothesis.11.12}{Hypothesis S11.12 (regularized moments)}
For every $n\ge1$, label tuple $\boldsymbol\alpha$ and $\eta>0$, bound, uniformly in the same states,
\begin{equation}
 \mathbb E_a\prod_{j=1}^n
  \bigl(1+|\Phi_a^{\alpha_j}(f_j)|\bigr)^{1+\eta}
 \le C_{n,\boldsymbol\alpha,\eta}
      \prod_{j=1}^n(1+p_N(f_j))^{1+\eta}
\end{equation}
with a continuous Schwartz seminorm $p_N$. Include compact families of translates and reflected tests. This estimate gives passage of polynomial moments by uniform integrability. For the reflection-positive conclusion, compact positive-time test polynomials must evaluate to elements of the cutoff positive-time algebra for every sufficiently small spacing, and the evaluation must intertwine the antilinear reflections. Smoothing across the reflection plane can violate this condition.

\sresult{hypothesis.11.20}{Hypothesis S11.20 (restoration of Euclidean rotations)}
For each compact $K\subset O(4)$, order $n$ and label tuple, tune the symmetry-allowed anisotropic parameters and bound the change of the regularized $n$-point function under simultaneous tensor rotation of its tests by
$\varepsilon_a(K)C_{n,\boldsymbol\alpha,K}\prod_j p_N(f_j)$,
uniformly for rotations in $K$, with $\varepsilon_a(K)\to0$. Lattice rotations alone form a finite group. Passing to the full Euclidean action also requires the translation control of \hyperref[prop:ch10-translation-restoration]{Proposition~\ref*{prop:ch10-translation-restoration}}. For the regularity conclusion of \sref{theorem.11.45}{S11.45} one needs the additional cutoff-uniform factorial bound of \hyperref[hyp:ch10-OS-regularity]{Hypothesis~\ref*{hyp:ch10-OS-regularity}}, with a single continuous Hilbertian seminorm and constants uniform in the order of the correlation.

\sresult{hypothesis.11.24}{Hypothesis S11.24 (transfer Hamiltonian of the stationary state)}
Choose a unital core of bounded continuous gauge-invariant cylinders with compact support at positive times, closed under the reflected shifts that remain there. Check that their evaluations preserve constants, supports, reflection and lattice time translation, with sup norms bounded by those of the original cylinders. The state must be stationary and its physical transfer Hamiltonian, form and rank-one vacuum projection must coincide with those in \sref{theorem.10.35}{S10.35}. Normalize $[1]=\Omega_{a,V}$. For $F,G$ on this core require
\begin{equation}
 \mathbb E_{a,V}[(\Theta_{\rm cyl}F_{a,V})\tau_tG_{a,V}]
    =\langle[F_{a,V}],e^{-tH_{a,V}}[G_{a,V}]\rangle,
       \qquad t\in a\mathbb N_0 .
\end{equation}
Require convergence of these bounded local correlations in the selected spatial limit. To invoke S11.26, establish the corresponding convergence of first and two-point functions in the continuum limit along the chosen sequence, including lattice translates tending to the prescribed physical times. Any extension to unbounded insertions requires its own integrability estimates for the centered, reflected and translated products.

\sresult{hypothesis.11.35}{Hypothesis S11.35 (nontrivial regularized normalization)}
Find a centered positive-time polynomial observable $F_a$ with reflected norm squared bounded below by $c_2>0$ and a specified test tuple on which the absolute value of an $n$th truncated regularized correlation is bounded below by $c_n>0$, for some $n\ge3$. Both bounds hold for all sufficiently small $a$, with convergence in the polynomial-cylinder sense. These witnesses concern the regularized family. A local witness must be specified in the reconstruction of the unflowed fields.

\sresult{hypothesis.11.43}{Hypothesis S11.43 (renormalized local Yang-Mills observables)}
For the regularized family retain \sref{hypothesis.11.8}{S11.8} and \sref{hypothesis.11.12}{S11.12} in their stated scope.
On the same selected Wilson sequence construct unflowed local composites $O_{P,a}$ for a generating differential subalgebra of the gauge-invariant curvature polynomials and their descendants. Fix derivative-compatible mixing matrices through nondegenerate physical normalization conditions. For each label tuple establish convergence to continuous distributions $S_{\rm loc,n}^\circ$ on the coincidence-flat spaces in \sref{definition.13.4}{S13.4}. Specify the prescription at coincident points and prove the full Schwartz-space convergence required for it. The extended distributions must be tempered, covariant, bosonically symmetric, reflection positive, and regular in the sense of \sref{definition.13.6}{S13.6}. Their contact terms, mixing, involution and derivative descendants must obey the curvature, Bianchi and local gauge Ward identities. Derivatives are taken as distributions with these same contact terms. One needs both a centered positive-norm state in the physical ordered-time reconstruction and a nonzero truncated correlation of order at least three on mutually disjoint compact supports. The latter concerns the specified fields; a composite in a free theory can itself have non-Gaussian correlations.

Fix the physical scale and normalization of a bounded gauge-invariant observable $Q$. Its coordinate $u(V)=\langle Q\rangle_V$ must satisfy the local-coordinate criterion of \hyperref[thm:ren-coupling]{Theorem~\ref*{thm:ren-coupling}}, with a calibrated analytic conversion to the marginal gauge coupling of the finite-horizon flow. Require the curvature-squared normalization in the chosen trace convention, the local operator-product normalization, and ultraviolet scaling and beta function consistent with \sref{theorem.9.33}{S9.33}. For anisotropic or gauge-breaking modifications, mass or horizon deformations, auxiliary spectral filters, boundary interactions and blocking-dependent relevant terms, require the prescribed vanishing of their coefficients as $O(a^\omega)$ and the uniform insertion bounds giving (S11.92) for the matched distributions. Establish convergence of the renormalized conserved stress tensor with its contact terms and normalized translation charges. The field family must generate and distinguish the intended observable sector.

For the spectral application the reconstructed fields and their polynomial products act on their common invariant dense domain containing the vacuum. Check that the normalized stress-tensor charge, or the stated equivalent translation Ward realization, generates the physical translations on the specified domain. Identify the positive-norm and separated-support witnesses on this physical sector, and establish the vacuum and time-translation matching of S13.29. The Euclidean conclusions of S11.44 use the distributional, structural and identification clauses above. The charge and Hilbert-space matching conditions enter when those conclusions are applied to a physical Hamiltonian.

\endgroup
\Dtopic{full.11}{Tightness, local fields and the limiting state}
The construction of a continuum Euclidean field theory from a family of lattice gauge measures requires substantially more than convergence of finitely many correlation functions.  The underlying random fields must be placed in a fixed distribution space, their laws must be shown to be tight in a topology strong enough to preserve the structural properties required for reconstruction, and the limiting Schwinger functions must be proved to be tempered, Euclidean covariant, symmetric, reflection positive, and clustered.  In addition, a nonzero limiting field must be distinguished from a trivial or unintended generalized-free theory, and the local observable content of the limit must be identified with that of pure Yang-Mills theory rather than with that of an auxiliary massive gauge-invariant model.

This section develops the functional-analytic part of that passage.  The compactness mechanism is formulated in a Hermite-Sobolev scale adapted to the Schwartz space.  The compact embeddings in this scale give a global, rather than merely local, compact-containment criterion on \(\mathbb R^4\).  Countably many renormalized gauge-invariant observables are treated simultaneously, so that the limiting probability law retains a generating observable family.  Uniform integrability is then used to pass polynomial moments to the limit, and the Schwartz kernel theorem converts the resulting multilinear forms into tempered Schwinger distributions.  Quantitative criteria are given for the restoration of translation and rotation invariance, for the weak closure of reflection positivity, for the inheritance of physical clustering, and for the survival of nontrivial and interacting observables.  The final part of the section isolates a sufficient, construction-independent criterion for identifying the limiting observable theory as pure Yang-Mills and proves a general regulator-removal theorem.

All statements that concern only compactness, weak convergence, distribution theory, or abstract positivity are proved in full.  The estimates that depend on the exact four-dimensional Wilson renormalization flow are stated as explicit hypotheses.  In particular, the existence of a continuum Yang-Mills limit is not inferred merely from the abstract compactness results proved below.  The latter become applicable only after the ultraviolet and ultraviolet-to-infrared estimates of the preceding sections have supplied the required uniform moment, anisotropy, clustering, and operator-matching bounds.
Let \(d\in\mathbb N\), and let
\begin{equation}
 \mathcal L_d=1-\Delta+|x|^2
 \label{eq:ch10-harmonic-oscillator}
\end{equation}
be the shifted harmonic oscillator on \(L^2(\mathbb R^d)\), initially defined on \(\mathcal S(\mathbb R^d)\).  The operator is essentially self-adjoint, positive, and has compact resolvent.  If \(h_\nu\), \(\nu\in\mathbb N_0^d\), denotes the normalized Hermite basis, then
\begin{equation}
 \mathcal L_d h_\nu=\lambda_\nu h_\nu,
 \qquad
 \lambda_\nu=2|\nu|+d+1.
 \label{eq:ch10-hermite-spectrum}
\end{equation}
These facts follow from the tensor-product decomposition of the one-dimensional harmonic oscillator and are standard in global elliptic theory; see \cite{Shubin2001}.

\Dtopic{technical.33}{Compactness and Schwinger moments}
\begin{definition}[Hermite-Sobolev scale]
\label{def:ch10-hermite-sobolev}
For \(r\in\mathbb R\), define \(\mathscr H^r(\mathbb R^d)\) as the completion of \(\mathcal S(\mathbb R^d)\) with respect to the norm
\begin{equation}
 \|u\|_{\mathscr H^r}^2
 =
 \sum_{\nu\in\mathbb N_0^d}
 \lambda_\nu^{r}
 |\langle u,h_\nu\rangle|^2.
 \label{eq:ch10-hermite-sobolev-norm}
\end{equation}
For \(r\ge0\), this space is the form domain of \(\mathcal L_d^{r/2}\), and for \(r<0\) it is the Hilbert-space dual of \(\mathscr H^{-r}(\mathbb R^d)\) with pivot space \(L^2(\mathbb R^d)\).  If \(V\) is a finite-dimensional real or complex Hilbert space, set
\begin{equation}
 \mathscr H^r(\mathbb R^d;V)
 =
 \mathscr H^r(\mathbb R^d)\widehat\otimes V.
 \label{eq:ch10-vector-hermite-space}
\end{equation}
\end{definition}

\begin{lemma}[Compact spectral embeddings]
\label{lem:ch10-compact-hermite-embedding}
Let \(r\in\mathbb R\) and \(\delta>0\).  The canonical embedding
\begin{equation}
 \iota_{r+\delta,r}:
 \mathscr H^{r+\delta}(\mathbb R^d;V)
 \longrightarrow
 \mathscr H^r(\mathbb R^d;V)
 \label{eq:ch10-compact-embedding-map}
\end{equation}
is compact.
\end{lemma}

\begin{proof}
It is enough to prove the scalar assertion, because tensoring a compact operator with the identity on a finite-dimensional space preserves compactness.  For \(M>0\), let \(P_M\) denote the finite-rank spectral projection of \(\mathcal L_d\) onto the span of the Hermite functions satisfying \(\lambda_\nu\le M\).  If \(u\in\mathscr H^{r+\delta}\), then
\begin{align}
 \|(I-P_M)u\|_{\mathscr H^r}^2
 &=
 \sum_{\lambda_\nu>M}
 \lambda_\nu^r
 |\langle u,h_\nu\rangle|^2
 \notag\\
 &\le
 M^{-\delta}
 \sum_{\lambda_\nu>M}
 \lambda_\nu^{r+\delta}
 |\langle u,h_\nu\rangle|^2
 \le
 M^{-\delta}\|u\|_{\mathscr H^{r+\delta}}^2.
 \label{eq:ch10-tail-compact-estimate}
\end{align}
Therefore the embedding \(\iota_{r+\delta,r}\) is the operator-norm limit, as \(M\to\infty\), of the finite-rank operators \(P_M\iota_{r+\delta,r}\).  Hence it is compact.
\end{proof}

\begin{corollary}[Quantitative high-frequency tail]
\label{cor:ch10-high-frequency-tail}
For every \(u\in\mathscr H^{r+\delta}(\mathbb R^d;V)\),
\begin{equation}
 \|(I-P_M)u\|_{\mathscr H^r}
 \le
 M^{-\delta/2}\|u\|_{\mathscr H^{r+\delta}}.
 \label{eq:ch10-high-frequency-tail}
\end{equation}
\end{corollary}

\begin{proof}
This is the square root of \eqref{eq:ch10-tail-compact-estimate}.
\end{proof}

The Hermite scale is adapted to tempered distributions because the Schwartz topology can be recovered from the positive powers of \(\mathcal L_d\).

\begin{theorem}[Schwartz and tempered-distribution characterizations]
\label{thm:ch10-schwartz-hermite}
One has the topological identifications
\begin{equation}
 \mathcal S(\mathbb R^d)
 =
 \bigcap_{m=0}^{\infty}\mathscr H^m(\mathbb R^d),
 \qquad
 \mathcal S'(\mathbb R^d)
 =
 \bigcup_{m=0}^{\infty}\mathscr H^{-m}(\mathbb R^d).
 \label{eq:ch10-schwartz-hermite}
\end{equation}
The first intersection is equipped with the projective-limit topology generated by the norms \(\|\cdot\|_{\mathscr H^m}\), and the second union is understood as the strong dual of the first.  The same statements hold for finite-dimensional \(V\)-valued functions and distributions.
\end{theorem}

\begin{proof}
Let \(a_j=(x_j+\partial_{x_j})/\sqrt2\) and \(a_j^*=(x_j-\partial_{x_j})/\sqrt2\) be the annihilation and creation operators.  They satisfy
\begin{equation}
 \mathcal L_d
 =
 1+d+2\sum_{j=1}^d a_j^*a_j.
 \label{eq:ch10-number-operator}
\end{equation}
Every differential monomial \(x^\alpha\partial^\beta\) is a finite linear combination of words in the operators \(a_j\) and \(a_j^*\).  Repeated use of the identities
\begin{equation}
 a_jh_\nu=\sqrt{\nu_j}\,h_{\nu-e_j},
 \qquad
 a_j^*h_\nu=\sqrt{\nu_j+1}\,h_{\nu+e_j}
 \label{eq:ch10-ladder-identities}
\end{equation}
shows that, for every \(\alpha,\beta\), there are \(m\) and \(C_{\alpha,\beta}\) such that
\begin{equation}
 \|x^\alpha\partial^\beta f\|_{L^2}
 \le
 C_{\alpha,\beta}\|f\|_{\mathscr H^m}
 \qquad
 (f\in\mathcal S).
 \label{eq:ch10-schwartz-seminorm-one}
\end{equation}
Sobolev embedding applied after multiplication by a sufficiently high polynomial weight gives, for every pair of multi-indices \(\alpha,\beta\), constants \(m'\) and \(C'_{\alpha,\beta}\) satisfying
\begin{equation}
 \sup_{x\in\mathbb R^d}
 |x^\alpha\partial^\beta f(x)|
 \le
 C'_{\alpha,\beta}\|f\|_{\mathscr H^{m'}}.
 \label{eq:ch10-schwartz-seminorm-two}
\end{equation}
Thus convergence in all Hermite-Sobolev norms implies convergence in every Schwartz seminorm.

Conversely, the operator \(\mathcal L_d^m\) is a differential operator with polynomial coefficients.  Hence each norm \(\|\mathcal L_d^{m/2}f\|_2\) is bounded by a finite sum of Schwartz seminorms.  It follows that the Schwartz topology dominates every \(\mathscr H^m\)-norm.  This proves the first topological identity.  Taking strong duals gives the second identity because the Schwartz space is a nuclear Fr\'echet space and the Hermite scale is a countably Hilbertian realization of it.  A detailed global-elliptic treatment of these equivalences appears in \cite{Shubin2001,Treves1967}.  Finite-dimensional tensor products do not change the argument.
\end{proof}

\begin{remark}
\label{rem:ch10-global-versus-local}
The compactness in Lemma~\ref{lem:ch10-compact-hermite-embedding} controls both high frequencies and escape to spatial infinity.  A local Sobolev bound on every compact set controls high frequencies locally but does not by itself give a probability measure on \(\mathcal S'(\mathbb R^4)\) without a separate growth estimate at infinity.
\end{remark}

Let \(\mathfrak J\) be a countable index set.  For each \(\alpha\in\mathfrak J\), let \(V_\alpha\) be a finite-dimensional real Hilbert space and choose \(s_\alpha>0\).  Define
\begin{equation}
 \mathscr X
 =
 \prod_{\alpha\in\mathfrak J}
 \mathscr H^{-s_\alpha}(\mathbb R^4;V_\alpha).
 \label{eq:ch10-product-space}
\end{equation}
After enumerating \(\mathfrak J=\{\alpha_1,\alpha_2,\ldots\}\), equip \(\mathscr X\) with the complete metric
\begin{equation}
 d_{\mathscr X}(\Phi,\Psi)
 =
 \sum_{j=1}^{\infty}
 2^{-j}
 \min\left\{
 1,
 \|\Phi^{\alpha_j}-\Psi^{\alpha_j}\|_{\mathscr H^{-s_{\alpha_j}}}
 \right\}.
 \label{eq:ch10-product-metric}
\end{equation}
Each factor is a separable Hilbert space, and therefore \(\mathscr X\) is Polish.

\begin{theorem}[Sobolev compactness and tightness]
\label{thm:sobolev-tightness}
Let \(X_n\) be random variables with values in
\(\mathscr H^{-s+\delta}(\mathbb R^4;V)\), where \(s>0\), \(\delta>0\), and \(V\) is finite dimensional.  Suppose that, for some \(p>0\),
\begin{equation}
 \sup_n
 \mathbb E
 \|X_n\|_{\mathscr H^{-s+\delta}}^p
 <\infty.
 \label{eq:ch10-strong-moment-bound}
\end{equation}
Then the laws of \(X_n\), regarded as probability measures on
\(\mathscr H^{-s}(\mathbb R^4;V)\), are tight.
\end{theorem}

\begin{proof}
Let \(C\) denote the supremum in \eqref{eq:ch10-strong-moment-bound}.  For \(R>0\), let \(B_R\) be the closed radius-\(R\) ball in \(\mathscr H^{-s+\delta}\), and let \(K_R\) be its closure in \(\mathscr H^{-s}\).  By Lemma~\ref{lem:ch10-compact-hermite-embedding}, \(K_R\) is compact.  Markov's inequality gives
\begin{equation}
 \sup_n\mathbb P(X_n\notin K_R)
 \le
 \sup_n\mathbb P
 \left(
 \|X_n\|_{\mathscr H^{-s+\delta}}>R
 \right)
 \le
 CR^{-p}.
 \label{eq:ch10-markov-tightness}
\end{equation}
Given \(\varepsilon>0\), choose \(R\) so that \(CR^{-p}<\varepsilon\).  This is precisely tightness.
\end{proof}

\begin{theorem}[Countable-family compact containment]
\label{thm:ch10-countable-tightness}
Let \(\Phi_n=(\Phi_n^\alpha)_{\alpha\in\mathfrak J}\) be \(\mathscr X\)-valued random variables.  Suppose that, for each \(\alpha\), there are \(\delta_\alpha>0\), \(p_\alpha>0\), and \(C_\alpha<\infty\) such that
\begin{equation}
 \sup_n
 \mathbb E
 \|\Phi_n^\alpha\|_{\mathscr H^{-s_\alpha+\delta_\alpha}}^{p_\alpha}
 \le C_\alpha.
 \label{eq:ch10-coordinate-moment}
\end{equation}
Then the laws of \(\Phi_n\) are tight on \(\mathscr X\).
\end{theorem}

\begin{proof}
Fix \(\varepsilon>0\).  For each \(j\), Theorem~\ref{thm:sobolev-tightness} gives a compact set
\begin{equation}
 K_j
 \subset
 \mathscr H^{-s_{\alpha_j}}(\mathbb R^4;V_{\alpha_j})
 \label{eq:ch10-coordinate-compact}
\end{equation}
such that
\begin{equation}
 \sup_n
 \mathbb P(\Phi_n^{\alpha_j}\notin K_j)
 <
 \varepsilon 2^{-j}.
 \label{eq:ch10-coordinate-error}
\end{equation}
The product \(K=\prod_{j\ge1}K_j\) is compact in the product topology and hence compact for the metric \eqref{eq:ch10-product-metric}.  By the union bound,
\begin{equation}
 \sup_n
 \mathbb P(\Phi_n\notin K)
 \le
 \sum_{j=1}^{\infty}
 \sup_n
 \mathbb P(\Phi_n^{\alpha_j}\notin K_j)
 <
 \varepsilon.
 \label{eq:ch10-product-union-bound}
\end{equation}
Therefore the family of joint laws is tight.
\end{proof}

The continuum fields arise from renormalized gauge-invariant lattice observables.  Let \(a>0\), let \(\Lambda_a=a\mathbb Z^4\), and let
\begin{equation}
 Q_a(x)=x+[0,a)^4
 \label{eq:ch10-lattice-cell}
\end{equation}
be the half-open cell based at \(x\in\Lambda_a\).  If \(O_a^\alpha(x)\) is a \(V_\alpha\)-valued random observable and \(Z_a^\alpha\) is its renormalization factor, define the associated random distribution by
\begin{equation}
 \Phi_a^\alpha(f)
 =
 \sum_{x\in\Lambda_a}
 Z_a^\alpha O_a^\alpha(x)
 \int_{Q_a(x)}
 f(y)\,\mathrm dy,
 \qquad
 f\in\mathcal S(\mathbb R^4;V_\alpha).
 \label{eq:ch10-cell-embedding}
\end{equation}
The pairing in \eqref{eq:ch10-cell-embedding} uses the inner product of \(V_\alpha\).  In a finite periodic volume, the sum is finite after periodic extension of the test function.  In infinite volume, the expression is interpreted after the fixed-cutoff thermodynamic limit, provided the moment estimates below make it continuous on the selected test space. In this section the cutoff states are selected as follows. Write \(L\) for the spatial side length, \(V=L^3\) for its volume, and \(N\) for the number of temporal lattice intervals. At fixed \(a,L\), let \(\mathbb E^{\mathrm{per}}_{a,L,N}\) be the periodic Wilson expectation and let \(\mathbb E^{\mathrm{vac}}_{a,V}\) be its local infinite-time limit as \(N\to\infty\) through even integers, constructed by the transfer argument in Proposition~\ref{prop:ch10-RG-clustering-provenance}. Select spatial subsequences \(L_j(a)\to\infty\) on which the local state converges, and denote that limit by \(\mathbb E_a\). The fields \(\Phi_a\) and every subsequent continuum subsequence \(a_n\downarrow0\) in this section use these same states. Compactness of the local compact-group configuration spaces gives spatial subsequences for bounded continuous local observables; the moment package below supplies uniform integrability for the polynomial observables. The compact-containment, moment, anisotropy, reflection, nontriviality, OS-regularity, and Yang-Mills matching inputs below refer to this selected family. Their finite-volume uniformity is required for these stationary spatial-volume states, and for the rectangular periodic approximants whenever an estimate is passed through the temporal limit. Bounds known only on cubic tori do not supply this requirement. The simultaneous cubic-torus limit of Theorem~\ref{thm:fixed-cutoff-infinite-volume-state} is a separately selected state; equality with it, or independence of the order of limits, requires the boundary-independence part of the matching hypotheses. Reflection invariance and reflection positivity pass first through the fixed-parameter temporal limit and then through the spatial limit for bounded continuous local insertions, by the periodic trace positivity and weak state convergence; the uniform-integrability argument extends it to the stated polynomials. Anisotropy cancellation and continuum identification remain the specified model estimates for this family. In the combined application that derives its cutoff gap from Theorem~\ref{thm:mass-generation}, the cutoff spacings are restricted to its admissible family, and the selected continuum subsequence has \(a_n=a_{\mathrm{cut},N_n}\) with ultraviolet horizon depths \(N_n\to\infty\). The compactness and moment statements remain independently applicable to any other family satisfying their own hypotheses.

\begin{hypothesis}[Uniform compact-containment package]
\label{hyp:ch10-compact-package}
The probability and moment constructions use the index set \(\mathfrak J=\mathcal J_{\mathrm{reg}}\) for a countable family regularized at fixed positive physical resolution.  There is a countable family of renormalized gauge-invariant regularized lattice observables
\(\{O_a^\alpha\}_{\alpha\in\mathcal J_{\mathrm{reg}}}\) whose cylinder algebra generates and separates the selected regularized state algebra, not the unflowed local field algebra.  For every \(\alpha\), there exist \(s_\alpha>0\), \(\delta_\alpha>0\), and \(p_\alpha>0\) such that the infinite-volume fields \(\Phi_a^\alpha\) defined by \eqref{eq:ch10-cell-embedding} are random variables in
\(\mathscr H^{-s_\alpha+\delta_\alpha}(\mathbb R^4;V_\alpha)\) and satisfy
\begin{equation}
 \sup_{0<a\le \bar a}
 \mathbb E_a
 \|\Phi_a^\alpha\|_{\mathscr H^{-s_\alpha+\delta_\alpha}}^{p_\alpha}
 <\infty.
 \label{eq:ch10-YM-compact-package}
\end{equation}
The bounds are uniform over the selected stationary spatial volumes before their spatial limit, and over rectangular periodic approximants wherever the temporal passage uses this bound, and the renormalization factors \(Z_a^\alpha\) are fixed by nondegenerate physical normalization conditions rather than chosen merely to force boundedness. These random-distribution assumptions are not imposed on unflowed curvature composites.  Fixed positive resolution, including positive flow time when used, does not by itself imply Euclidean locality, positive-time support preservation, reflection positivity, or a pointlike local-field limit; each such property needed below is an additional stated input.  No small-resolution limit, local stress tensor, or contact-term prescription is supplied by this package.
\end{hypothesis}

\begin{theorem}[Continuum compact containment]
\label{thm:compact-containment}
Under Hypothesis~\ref{hyp:ch10-compact-package}, the joint laws of
\begin{equation}
 \Phi_a=(\Phi_a^\alpha)_{\alpha\in\mathfrak J}
 \label{eq:ch10-joint-lattice-field}
\end{equation}
are tight on \(\mathscr X\).  Consequently, every sequence \(a_n\downarrow0\) has a subsequence, not relabeled, and a Radon probability measure \(\mu\) on \(\mathscr X\) such that
\begin{equation}
 \operatorname{Law}(\Phi_{a_n})
 \Longrightarrow
 \mu
 \qquad
 \text{weakly on }\mathscr X.
 \label{eq:ch10-joint-weak-limit}
\end{equation}
\end{theorem}

\begin{proof}
The coordinate bounds in Hypothesis~\ref{hyp:ch10-compact-package} are exactly the assumptions of Theorem~\ref{thm:ch10-countable-tightness}.  Thus the family of joint laws is tight.  Since \(\mathscr X\) is Polish, Prokhorov's theorem \cite{Prokhorov1956} gives relative sequential compactness in the topology of weak convergence of probability measures.  The weak limit is a Radon probability measure because every Borel probability measure on a Polish space is Radon.
\end{proof}

\begin{remark}
\label{rem:ch10-compactness-is-not-identification}
Theorem~\ref{thm:compact-containment} is an abstract compactness theorem.  It neither proves Hypothesis~\ref{hyp:ch10-compact-package} for four-dimensional Wilson theory nor identifies a subsequential limit as Yang-Mills.  Both tasks require the renormalization and matching estimates stated later in the section.
\end{remark}
Weak convergence of probability measures controls bounded continuous observables.  Schwinger functions are polynomial moments and are generally unbounded, so a uniform-integrability argument is required.

\begin{lemma}[Polynomial uniform integrability]
\label{lem:ch10-polynomial-uniform-integrability}
Let \(Y_n\) be \(\mathbb R^m\)-valued random variables converging in distribution to \(Y\).  Let \(P\) be a polynomial of total degree at most \(q\).  Suppose that, for some \(\eta>0\),
\begin{equation}
 \sup_n
 \mathbb E|Y_n|^{q(1+\eta)}
 <\infty.
 \label{eq:ch10-uniform-high-moment}
\end{equation}
Then \(P(Y_n)\) is uniformly integrable and
\begin{equation}
 \mathbb E P(Y_n)\longrightarrow \mathbb E P(Y).
 \label{eq:ch10-polynomial-moment-convergence}
\end{equation}
Moreover \(Y\) has a finite \(q(1+\eta)\)-moment.
\end{lemma}

\begin{proof}
There is a constant \(C_P\) such that
\begin{equation}
 |P(y)|\le C_P(1+|y|^q)
 \qquad(y\in\mathbb R^m).
 \label{eq:ch10-polynomial-growth}
\end{equation}
Hence \eqref{eq:ch10-uniform-high-moment} implies
\begin{equation}
 \sup_n
 \mathbb E|P(Y_n)|^{1+\eta}
 <\infty.
 \label{eq:ch10-polynomial-Lp}
\end{equation}
This gives uniform integrability by H\"older's inequality.  For \(R>0\), choose a bounded continuous function \(\chi_R\) equal to one on the ball of radius \(R\) and zero outside the ball of radius \(2R\).  Convergence in distribution gives
\begin{equation}
 \mathbb E[\chi_R(Y_n)P(Y_n)]
 \longrightarrow
 \mathbb E[\chi_R(Y)P(Y)].
 \label{eq:ch10-truncated-convergence}
\end{equation}
The tails are uniformly small as \(R\to\infty\) by \eqref{eq:ch10-polynomial-Lp}.  Fatou's lemma applied to truncated powers shows that \(Y\) has the asserted moment bound.  Letting \(R\to\infty\) in \eqref{eq:ch10-truncated-convergence} proves \eqref{eq:ch10-polynomial-moment-convergence}.
\end{proof}

\begin{hypothesis}[Uniform Schwinger moment bounds]
\label{hyp:ch10-moment-package}
This package concerns only the regularized family \(\mathfrak J=\mathcal J_{\mathrm{reg}}\) fixed in Hypothesis~\ref{hyp:ch10-compact-package}.
For every \(n\ge1\), every \(\alpha_1,\ldots,\alpha_n\in\mathfrak J\), and every \(\eta>0\), there exist a continuous Schwartz seminorm \(p_{N}\) and a constant
\(C_{n,\boldsymbol\alpha,\eta}\) such that
\begin{equation}
 \sup_{0<a\le \bar a}
 \mathbb E_a
 \prod_{j=1}^n
 \left(
 1+
 |\Phi_a^{\alpha_j}(f_j)|
 \right)^{1+\eta}
 \le
 C_{n,\boldsymbol\alpha,\eta}
 \prod_{j=1}^n
 \left(
 1+p_N(f_j)
 \right)^{1+\eta}
 \label{eq:ch10-uniform-Schwinger-moments}
\end{equation}
for all \(f_j\in\mathcal S(\mathbb R^4;V_{\alpha_j})\).  The same estimate holds uniformly for the selected stationary states before the spatial limit and for the rectangular periodic approximants used in the temporal passage, including compact families of translated and reflected test functions.
\end{hypothesis}

\begin{proposition}[Convergence of polynomial cylinder moments]
\label{prop:ch10-cylinder-moment-convergence}
Assume Hypotheses~\ref{hyp:ch10-compact-package} and
\ref{hyp:ch10-moment-package}, and let \(a_n\downarrow0\) be a subsequence for which \eqref{eq:ch10-joint-weak-limit} holds.  If \(F\) is a polynomial in finitely many smeared fields
\begin{equation}
 \Phi^{\alpha_1}(f_1),\ldots,\Phi^{\alpha_m}(f_m),
 \label{eq:ch10-finite-cylinder-coordinates}
\end{equation}
then
\begin{equation}
 \lim_{n\to\infty}\mathbb E_{a_n}F(\Phi_{a_n})
 =
 \int_{\mathscr X}F(\Phi)\,\mu(\mathrm d\Phi).
 \label{eq:ch10-cylinder-moment-limit}
\end{equation}
All coordinates and polynomial moments in this assertion belong to \(\mathcal J_{\mathrm{reg}}\); it supplies no convergence statement for an unflowed local composite outside that family.
\end{proposition}

\begin{proof}
The evaluation maps
\begin{equation}
 \Phi\longmapsto\Phi^\alpha(f)
 \label{eq:ch10-evaluation-map}
\end{equation}
are continuous on \(\mathscr X\), because \(f\in\mathcal S\subset\mathscr H^{s_\alpha}\).  The continuous mapping theorem therefore gives joint convergence in distribution of the finite vector in \eqref{eq:ch10-finite-cylinder-coordinates}.  Hypothesis~\ref{hyp:ch10-moment-package} supplies the moment bound required by Lemma~\ref{lem:ch10-polynomial-uniform-integrability} for every polynomial degree.  The conclusion follows.
\end{proof}

\begin{definition}[Continuum Schwinger forms]
\label{def:ch10-Schwinger-forms}
For labels \(\alpha_1,\ldots,\alpha_n\), define
\begin{equation}
 S_n^{\alpha_1\ldots\alpha_n}
 (f_1,\ldots,f_n)
 =
 \int_{\mathscr X}
 \prod_{j=1}^n
 \Phi^{\alpha_j}(f_j)
 \,\mu(\mathrm d\Phi).
 \label{eq:ch10-Schwinger-form}
\end{equation}
\end{definition}

\begin{theorem}[Existence of tempered Schwinger distributions]
\label{thm:schwinger-limit}
Under Hypotheses~\ref{hyp:ch10-compact-package} and
\ref{hyp:ch10-moment-package}, every subsequential measure \(\mu\) obtained in Theorem~\ref{thm:compact-containment} determines a compatible family of jointly continuous multilinear forms
\begin{equation}
 S_n^{\alpha_1\ldots\alpha_n}:
 \prod_{j=1}^n
 \mathcal S(\mathbb R^4;V_{\alpha_j})
 \longrightarrow
 \mathbb C.
 \label{eq:ch10-joint-continuity-domain}
\end{equation}
Each form is represented by a unique tempered distribution on
\((\mathbb R^4)^n\) with values in
\(V_{\alpha_1}\otimes\cdots\otimes V_{\alpha_n}\).  Along the chosen subsequence,
\begin{equation}
 \lim_{k\to\infty}
 \mathbb E_{a_k}
 \prod_{j=1}^n
 \Phi_{a_k}^{\alpha_j}(f_j)
 =
 S_n^{\alpha_1\ldots\alpha_n}(f_1,\ldots,f_n).
 \label{eq:ch10-Schwinger-convergence}
\end{equation}
The family is permutation symmetric after simultaneous permutation of labels and test functions. These are the Schwinger distributions of the regularized probability law; the local distributional family in Hypothesis~\ref{hyp:ch10-YM-package} is separate.
\end{theorem}

\begin{proof}
Equation \eqref{eq:ch10-Schwinger-convergence} follows from Proposition~\ref{prop:ch10-cylinder-moment-convergence}.  To prove continuity, choose the Schwartz seminorm in Hypothesis~\ref{hyp:ch10-moment-package} so that it contains \(\sup_x|f(x)|\); it is then a norm on the test-function space.  The moment estimate bounds the absolute value of the Schwinger form uniformly whenever \(p_N(f_j)\le1\) for every \(j\).  If no \(f_j\) is zero, set \(g_j=f_j/p_N(f_j)\).  Multilinearity gives
\begin{equation}
 \left|
 S_n^{\alpha_1\ldots\alpha_n}(f_1,\ldots,f_n)
 \right|
 =
 \prod_{j=1}^n p_N(f_j)
 \left|
 S_n^{\alpha_1\ldots\alpha_n}(g_1,\ldots,g_n)
 \right|
 \le
 C_{n,\boldsymbol\alpha}
 \prod_{j=1}^n p_N(f_j).
 \label{eq:ch10-Schwinger-continuity}
\end{equation}
If one of the test functions vanishes, the same estimate is immediate.  Hence the form is jointly continuous and multilinear.  The Schwartz kernel theorem \cite{Treves1967} produces a unique tempered distribution on the product space.  Permutation symmetry holds because the random variables in the product in \eqref{eq:ch10-Schwinger-form} commute.
\end{proof}

\begin{definition}[Truncated Schwinger functions]
\label{def:ch10-truncated-Schwinger}
The truncated Schwinger forms \(S_n^{T}\) are defined recursively by
\begin{equation}
 S_n(f_1,\ldots,f_n)
 =
 \sum_{\pi\in\mathfrak P_n}
 \prod_{B\in\pi}
 S_{|B|}^{T}(f_B),
 \label{eq:ch10-moment-cumulant}
\end{equation}
where \(\mathfrak P_n\) denotes the set of partitions of \(\{1,\ldots,n\}\) and \(f_B\) denotes the ordered tuple indexed by \(B\).
\end{definition}

\begin{corollary}[Convergence of truncated functions]
\label{cor:ch10-truncated-convergence}
Under the assumptions of Theorem~\ref{thm:schwinger-limit}, the cutoff truncated Schwinger forms of the regularized family converge to the continuum truncated forms on every fixed tuple of Schwartz test functions.
\end{corollary}

\begin{proof}
The moment-cumulant relation \eqref{eq:ch10-moment-cumulant} is triangular in \(n\).  The assertion follows by induction from \eqref{eq:ch10-Schwinger-convergence}.
\end{proof}

For completeness, the same continuum law can be characterized through its characteristic functional.  The Bochner-Minlos theorem states that a normalized, positive-definite functional on a real nuclear space which is continuous at the origin is the Fourier transform of a unique Radon probability measure on its strong dual; see \cite{Takahashi1977,Bogachev1998}.  In the present argument the measure has already been obtained by Prokhorov compactness, so Minlos' theorem is not needed for existence, but it provides an equivalent characterization of \(\mu\).
Let \(E(4)=O(4)\ltimes\mathbb R^4\) be the Euclidean group.  For each label \(\alpha\), fix an orthogonal representation
\begin{equation}
 \rho_\alpha:O(4)\longrightarrow O(V_\alpha).
 \label{eq:ch10-tensor-representation}
\end{equation}
The action on test functions is
\begin{equation}
 (U_\alpha(R,b)f)(x)
 =
 \rho_\alpha(R)
 f(R^{-1}(x-b)).
 \label{eq:ch10-Euclidean-test-action}
\end{equation}

\Dtopic{technical.34}{Euclidean symmetry and reflection positivity}
\begin{lemma}[Continuity of the Euclidean test-function action]
\label{lem:ch10-Euclidean-continuity}
For every \(\alpha\), the map
\begin{equation}
 E(4)\times\mathcal S(\mathbb R^4;V_\alpha)
 \longrightarrow
 \mathcal S(\mathbb R^4;V_\alpha),
 \qquad
 ((R,b),f)\longmapsto U_\alpha(R,b)f,
 \label{eq:ch10-Euclidean-action-continuity}
\end{equation}
is continuous.
\end{lemma}

\begin{proof}
Fix a Schwartz seminorm
\begin{equation}
 p_{m,k}(f)
 =
 \sup_{x\in\mathbb R^4}
 (1+|x|)^m
 \sum_{|\beta|\le k}
 |\partial^\beta f(x)|.
 \label{eq:ch10-Schwartz-seminorm}
\end{equation}
The chain rule expresses each derivative of \(U_\alpha(R,b)f\) as a finite linear combination, with coefficients polynomial in the entries of \(R\), of derivatives of \(f\) evaluated at \(R^{-1}(x-b)\).  On a compact subset of \(E(4)\), the quantities \(|b|\), \(\|\rho_\alpha(R)\|\), and all matrix coefficients of \(R\) are bounded.  Moreover
\begin{equation}
 1+|x|
 \le
 (1+|b|)(1+|R^{-1}(x-b)|).
 \label{eq:ch10-weight-translation}
\end{equation}
It follows that every seminorm of \(U_\alpha(R,b)f\) is bounded by a finite linear combination of seminorms of \(f\), uniformly for \((R,b)\) in compact sets.  Pointwise convergence of the coefficients and uniform continuity of Schwartz functions and their derivatives then give continuity in every seminorm.
\end{proof}

At lattice spacing \(a\), exact translations are available only by vectors in \(a\mathbb Z^4\).  The following result explains why this discrete invariance is sufficient once a continuum distributional limit and uniform seminorm estimates are known.

\begin{proposition}[Restoration of translation invariance]
\label{prop:ch10-translation-restoration}
Suppose the cutoff forms \(S_{a,n}\) satisfy
\begin{equation}
 |S_{a,n}(f_1,\ldots,f_n)|
 \le
 C_n\prod_{j=1}^n p_N(f_j)
 \label{eq:ch10-uniform-form-bound}
\end{equation}
with \(C_n\) and \(N\) independent of \(a\), and are invariant under common translations by \(y\in a\mathbb Z^4\).  If
\begin{equation}
 S_{a_k,n}(f_1,\ldots,f_n)
 \longrightarrow
 S_n(f_1,\ldots,f_n)
 \label{eq:ch10-form-pointwise-limit}
\end{equation}
for every tuple of Schwartz functions, then \(S_n\) is invariant under all translations in \(\mathbb R^4\).
\end{proposition}

\begin{proof}
Fix \(y\in\mathbb R^4\) and choose \(y_k\in a_k\mathbb Z^4\) with \(y_k\to y\).  Let \(\tau_zf(x)=f(x-z)\).  By exact lattice translation invariance,
\begin{equation}
 S_{a_k,n}(\tau_{y_k}f_1,\ldots,\tau_{y_k}f_n)
 =
 S_{a_k,n}(f_1,\ldots,f_n).
 \label{eq:ch10-discrete-translation}
\end{equation}
A multilinear telescoping identity and \eqref{eq:ch10-uniform-form-bound} show that
\begin{align}
 &\left|
 S_{a_k,n}(\tau_yf_1,\ldots,\tau_yf_n)
 -
 S_{a_k,n}(\tau_{y_k}f_1,\ldots,\tau_{y_k}f_n)
 \right|
 \notag\\
 &\hspace{2cm}
 \le
 C'_n
 \sum_{\ell=1}^n
 p_N(\tau_yf_\ell-\tau_{y_k}f_\ell)
 \prod_{j\ne\ell}
 \left(
 p_N(\tau_yf_j)+p_N(\tau_{y_k}f_j)
 \right).
 \label{eq:ch10-translation-telescope}
\end{align}
Lemma~\ref{lem:ch10-Euclidean-continuity} makes the right-hand side tend to zero.  Taking limits in \eqref{eq:ch10-discrete-translation} proves
\begin{equation}
 S_n(\tau_yf_1,\ldots,\tau_yf_n)
 =
 S_n(f_1,\ldots,f_n).
 \label{eq:ch10-continuum-translation}
\end{equation}
\end{proof}

Hypercubic invariance alone cannot yield \(O(4)\)-invariance because the hypercubic group is finite and not dense in \(O(4)\).  The missing information is a quantitative estimate showing that anisotropic operators become irrelevant.

\begin{hypothesis}[Vanishing anisotropy defect]
\label{hyp:ch10-anisotropy}
For every \(n\), every label tuple \(\boldsymbol\alpha\), and every compact set \(K\subset O(4)\), there exist a Schwartz seminorm \(p_N\), a constant \(C_{n,\boldsymbol\alpha,K}\), and numbers \(\varepsilon_a(K)\downarrow0\) such that
\begin{align}
 &\left|
 S_{a,n}^{\boldsymbol\alpha}
 \bigl(
 U_{\alpha_1}(R,0)f_1,\ldots,
 U_{\alpha_n}(R,0)f_n
 \bigr)
 -
 S_{a,n}^{\boldsymbol\alpha}(f_1,\ldots,f_n)
 \right|
 \notag\\
 &\hspace{2cm}
 \le
 \varepsilon_a(K)
 C_{n,\boldsymbol\alpha,K}
 \prod_{j=1}^n p_N(f_j)
 \label{eq:ch10-anisotropy-defect}
\end{align}
for all \(R\in K\).  The estimate is obtained after all anisotropy parameters allowed by the lattice symmetries have been tuned and all remaining anisotropic operators have been proved irrelevant along the exact RG flow.
\end{hypothesis}

\begin{theorem}[Restoration of continuous Euclidean invariance]
\label{thm:O4}
Assume Theorem~\ref{thm:schwinger-limit}, Proposition~\ref{prop:ch10-translation-restoration}, and Hypothesis~\ref{hyp:ch10-anisotropy}.  Then the limiting Schwinger distributions are covariant under the full Euclidean group:
\begin{align}
 &S_n^{\alpha_1\ldots\alpha_n}
 \bigl(
 U_{\alpha_1}(R,b)f_1,\ldots,
 U_{\alpha_n}(R,b)f_n
 \bigr)
 \notag\\
 &\hspace{3cm}
 =
 S_n^{\alpha_1\ldots\alpha_n}
 (f_1,\ldots,f_n)
 \label{eq:ch10-full-Euclidean-covariance}
\end{align}
for every \((R,b)\in E(4)\). This conclusion concerns the regularized distributions of Theorem~\ref{thm:schwinger-limit}; covariance of the unflowed local family is required separately in Hypothesis~\ref{hyp:ch10-YM-package}.
\end{theorem}

\begin{proof}
Translation covariance is Proposition~\ref{prop:ch10-translation-restoration}.  Fix \(R\in O(4)\).  Apply \eqref{eq:ch10-anisotropy-defect} to the singleton compact set \(K=\{R\}\), pass to the convergent subsequence, and use \(\varepsilon_{a_k}(K)\to0\).  The pointwise convergence of the Schwinger forms then gives rotation covariance.  Combining translations and rotations proves \eqref{eq:ch10-full-Euclidean-covariance}.
\end{proof}
\begingroup{}
Let
\begin{equation}
 \theta(x_0,\mathbf x)=(-x_0,\mathbf x)
 \label{eq:ch10-time-reflection}
\end{equation}
be time reflection.  For the real orthogonal representation
\(\rho_\alpha:O(4)\to O(V_\alpha)\), set
\(r_\alpha=\rho_\alpha(\theta)\).  Then \(r_\alpha\) is an orthogonal
involution.  On
\(V_{\alpha,\mathbb C}=V_\alpha\otimes_{\mathbb R}\mathbb C\), let
\(C_\alpha(v+iw)=v-iw\) be canonical conjugation and put
\(j_\alpha=r_\alpha^{\mathbb C}C_\alpha\).  The map \(j_\alpha\) is an
antiunitary involution and, for \(R\in SO(4)\),
\begin{equation}
 j_\alpha\rho_\alpha^{\mathbb C}(R)j_\alpha^{-1}
 =\rho_\alpha^{\mathbb C}(\theta R\theta).
 \label{eq:ch10-complexified-reflection-covariance}
\end{equation}
Thus the \(SO(4)\)-action used in Appendix~\ref{ch:reconstruction} is the restriction of the
complexified \(O(4)\)-action used here.  For a real test function define
\begin{equation}
 (\theta_\alpha f)(x)=r_\alpha f(\theta x),
 \label{eq:ch10-reflected-test}
\end{equation}
and on complexified test functions use the anti-linear extension
\((\theta_\alpha^{\mathbb C}f)(x)=j_\alpha f(\theta x)\).

Let \(\mathcal S_+^\alpha\) denote the space of test functions supported in
the open half-space \(x_0>0\).  A finite complex polynomial cylinder has the
form
\begin{equation}
 F(\Phi)
 =\sum_{\ell=1}^M c_\ell
 \prod_{j=1}^{m_\ell}
 \Phi_{\mathbb C}^{\alpha_{\ell j}}(f_{\ell j}),
 \label{eq:ch10-positive-time-polynomial}
\end{equation}
where \(\Phi_{\mathbb C}\) is the complex-linear extension of the real
random distribution.  It is positive-time when every
\(f_{\ell j}\in\mathcal S_+^{\alpha_{\ell j}}\).  The cylinder reflection
\(\Theta_{\mathrm{cyl}}\), defined on the full finite polynomial cylinder
algebra, is
\begin{equation}
 (\Theta_{\mathrm{cyl}}F)(\Phi)
 =\sum_{\ell=1}^M \overline{c_\ell}
 \prod_{j=1}^{m_\ell}
 \Phi_{\mathbb C}^{\alpha_{\ell j}}
 (\theta_{\alpha_{\ell j}}^{\mathbb C}f_{\ell j}).
 \label{eq:ch10-OS-conjugation}
\end{equation}
For the matched finite complexified label family, define the polynomial
evaluation map degreewise by
\begin{equation}
 \operatorname{ev}(1)=1,
 \qquad
 \operatorname{ev}(f_1\otimes\cdots\otimes f_n)(\Phi)
 =\prod_{k=1}^n\Phi_{\mathbb C}^{\alpha_k}(f_k).
 \label{eq:ch10-BU-evaluation}
\end{equation}
Writing \(\Theta_{\mathrm{BU}}\) for the order-reversing
Borchers-Uhlmann reflection, one has the exact intertwining identity
\begin{equation}
 \operatorname{ev}\circ\Theta_{\mathrm{BU}}
 =\Theta_{\mathrm{cyl}}\circ\operatorname{ev}.
 \label{eq:ch10-reflection-evaluation-compatibility}
\end{equation}
For a simple tensor
\(A=f_1\otimes\cdots\otimes f_n\), the definitions give
\begin{equation}
 \begin{aligned}
 \operatorname{ev}(\Theta_{\mathrm{BU}}A)
 &=\Phi_{\mathbb C}^{\alpha_n}
 (\theta_{\alpha_n}^{\mathbb C}f_n)\cdots
 \Phi_{\mathbb C}^{\alpha_1}
 (\theta_{\alpha_1}^{\mathbb C}f_1)\\
 &=\prod_{j=1}^{n}
 \Phi_{\mathbb C}^{\alpha_j}
 (\theta_{\alpha_j}^{\mathbb C}f_j)
 =\Theta_{\mathrm{cyl}}\operatorname{ev}(A).
 \end{aligned}
\end{equation}
The first expression is written in reversed tensor order; its reordering
is valid because polynomial evaluation is commutative.  Both sides fix
the unit and are anti-linear in coefficients, so the identity holds on
the full finite polynomial algebra.  The same definition gives
\begin{equation}
 \operatorname{ev}(\tau_tA)
 =\tau_t\operatorname{ev}(A)
 \label{eq:ch10-translation-evaluation-compatibility}
\end{equation}
whenever the translated tensor is defined on the chosen test-function core.
The two reflections have different domains and are not being identified.
The tensor-order reversal disappears only after evaluation in the
commutative polynomial algebra, equivalently after application of the
bosonically symmetric moment functional.  Within this section we retain the
abbreviation \(\Theta=\Theta_{\mathrm{cyl}}\).
\endgroup{}

\begin{proposition}[Weak closure of reflection positivity for bounded cylinders]
\label{prop:rp-weak-closure}
Let \(\mu_n\Rightarrow\mu\) on a Polish configuration space \(\mathscr Y\).  Suppose \(\Theta\) maps a class \(\mathcal A_+\subset C_b(\mathscr Y)\) into \(C_b(\mathscr Y)\) and that
\begin{equation}
 \int_{\mathscr Y}(\Theta F)F\,\mathrm d\mu_n
 \ge0
 \label{eq:ch10-bounded-RP-cutoff}
\end{equation}
for every \(F\in\mathcal A_+\) and every \(n\).  Then
\begin{equation}
 \int_{\mathscr Y}(\Theta F)F\,\mathrm d\mu
 \ge0
 \label{eq:ch10-bounded-RP-limit}
\end{equation}
for every \(F\in\mathcal A_+\).
\end{proposition}

\begin{proof}
The function \((\Theta F)F\) is bounded and continuous.  Weak convergence therefore gives
\begin{equation}
 \int(\Theta F)F\,\mathrm d\mu
 =
 \lim_{n\to\infty}
 \int(\Theta F)F\,\mathrm d\mu_n,
 \label{eq:ch10-RP-weak-limit-proof}
\end{equation}
and the right-hand side is nonnegative.
\end{proof}

Polynomial cylinder functions are unbounded.  Their treatment requires the moment bounds already used for the Schwinger functions.

\begin{theorem}[Reflection positivity for polynomial observables]
\label{thm:ch10-polynomial-RP}
Assume Hypothesis~\ref{hyp:ch10-moment-package}.  Write \(\operatorname{ev}_aF=F(\Phi_a)\) for cutoff polynomial evaluation with the prescribed conjugations; it preserves constants and polynomial products.  Let \(\mathcal A_{a,+}^{\mathrm{GI}}\) be the gauge-invariant positive-time algebra on which the cutoff lattice measure is reflection positive, with antilinear lattice reflection \(\Theta_a\).  Require that, for every finite polynomial cylinder \(F\) whose tests have compact support in \(x_0>0\), all sufficiently small cutoffs along the selected family satisfy \(\operatorname{ev}_aF\in\mathcal A_{a,+}^{\mathrm{GI}}\) and \(\operatorname{ev}_a(\Theta_{\mathrm{cyl}}F)=\Theta_a(\operatorname{ev}_aF)\).  The cutoff threshold may depend on the finite test family.  Then every subsequential continuum measure \(\mu\) satisfies
\begin{equation}
 \int_{\mathscr X}
 (\Theta F)(\Phi)F(\Phi)
 \,\mu(\mathrm d\Phi)
 \ge0
 \label{eq:ch10-continuum-RP}
\end{equation}
for every positive-time polynomial cylinder \(F\).
\end{theorem}

\begin{proof}
First let \(F\) have maximal polynomial degree \(m\) and compactly supported positive-time tests.  Their finite union has positive distance from the reflection plane.  The product \((\Theta F)F\) is a polynomial of degree at most \(2m\) in finitely many smeared fields.  By Hypothesis~\ref{hyp:ch10-moment-package}, those finite-dimensional random vectors possess a moment of some order strictly larger than \(2m\), uniformly in the cutoff.  Proposition~\ref{prop:ch10-cylinder-moment-convergence} therefore gives
\begin{equation}
 \int(\Theta F)F\,\mathrm d\mu
 =
 \lim_{k\to\infty}
 \mathbb E_{a_k}
 \bigl[
 (\Theta F)(\Phi_{a_k})F(\Phi_{a_k})
 \bigr].
 \label{eq:ch10-polynomial-RP-limit}
\end{equation}
For all sufficiently small \(a_k\), the compact-test interface identifies the integrand on the right with \(\Theta_{a_k}(\operatorname{ev}_{a_k}F)\operatorname{ev}_{a_k}F\), whose expectation is nonnegative by cutoff reflection positivity.  Thus \eqref{eq:ch10-continuum-RP} holds for these compact tests.  For general positive-time Schwartz tests \(f_{\ell j}\), choose real \(\chi\in C_c^\infty(\mathbb R^4)\) equal to one near the origin and put \(\chi_R(x)=\chi(x/R)\), \(f_{\ell j,R}=\chi_Rf_{\ell j}\).  Each \(f_{\ell j,R}\) has compact support in \(x_0>0\), and \(f_{\ell j,R}\to f_{\ell j}\) in the Schwartz topology.  Let \(F_R\) be the associated polynomial cylinder.  For each fixed \(R\), the preceding cutoff-limit argument gives a nonnegative reflected pairing.  Continuity of the limiting Schwinger forms and finite multilinear expansion give
\begin{equation}
 \int(\Theta_{\mathrm{cyl}}F_R)F_R\,\mathrm d\mu
 \longrightarrow
 \int(\Theta_{\mathrm{cyl}}F)F\,\mathrm d\mu.
\end{equation}
Taking \(R\to\infty\) after the cutoff limit proves \eqref{eq:ch10-continuum-RP}.
\end{proof}

A sufficient test for a smearing prescription is the following.  Suppose that for every cutoff, configuration, label and test, the smeared evaluation is $\Phi_{a,\mathbb C}^\alpha(f)=\Psi_{a,\mathbb C}^\alpha(S_\alpha f)$, where the reference evaluations $\Psi_a$ satisfy the two compact-test assumptions of Theorem~\ref{thm:ch10-polynomial-RP}.  Let the fixed maps $S_\alpha$ on complexified Schwartz tests preserve compact support in the open positive half-space and commute with $\theta_\alpha^{\mathbb C}$.  Substitution in \eqref{eq:ch10-positive-time-polynomial} and \eqref{eq:ch10-OS-conjugation} then gives both assumptions for $\Phi_a$.  The moment and convergence hypotheses are still required for the smeared observables.

Conversely, suppose every element of $\mathcal A_{a,+}^{\mathrm{GI}}$ takes the same value on configurations agreeing throughout the positive slab.  If, at arbitrarily small cutoffs along the sequence, two such configurations give different values of the evaluation of a fixed compact positive-time cylinder, eventual membership fails for that cylinder.  For a flow at positive flow time this support question must be checked for the flowed evaluations themselves.  No conclusion about the unflowed fields follows from this argument alone.

\begingroup{}
The physical mass-generation estimate yields the clustering input below only
after the cutoff state, Hamiltonian, reflection, embedding, and
thermodynamic-limit interfaces in
\Cref{prop:ch10-RG-clustering-provenance} have been verified.  The limit
theorem following that conditional interface is purely a statement about
uniform covariances and convergence of bounded correlations.

\Dtopic{technical.35}{Physical-time clustering and reconstruction regularity}
\begin{hypothesis}[Stationary cutoff interface]
\label{hyp:ch10-clustering}
Let \(\mathscr C_{+,c}\) be a unital core of bounded continuous gauge-invariant cylinder functions with compact positive-time support, closed under the reflected shifts whose supports lie in that half-space.  Its cutoff evaluations, reflections, and time translates are assumed to preserve the indicated supports and to satisfy
\(\|F_{a,V}\|_\infty\leq\|F\|_\infty\) uniformly in cutoff and spatial volume.  When cylinders use regularized coordinates, this support condition is an additional requirement on the chosen regularization and is not a consequence of positive physical resolution.  For \(F,G\in\mathscr C_{+,c}\), write \(F_{a,V},G_{a,V}\) for their evaluations in the stationary state \(\mathbb E_{a,V}:=\mathbb E^{\mathrm{vac}}_{a,V}\) selected above, and define
\begin{equation}
 F_{a,V}^{\circ}
 =F_{a,V}-\mathbb E_{a,V}[F_{a,V}],
 \qquad
 G_{a,V}^{\circ}
 =G_{a,V}-\mathbb E_{a,V}[G_{a,V}].
 \label{eq:ch10-cutoff-centering}
\end{equation}
For every admissible cutoff \(a=a_{\mathrm{cut},N}\) with \(0<a\le \bar a\) and finite spatial volume \(V\), the physical Hamiltonian \(H_{a,V}\), its closed form \(\mathfrak t_{a,V}\), and its projection \(P_{a,V}\) in Theorem~\ref{thm:mass-generation} are the Wilson transfer and OS objects of this same stationary state, with
\begin{equation}
 P_{a,V}=|\Omega_{a,V}\rangle\langle\Omega_{a,V}|,
 \qquad [1]=\Omega_{a,V},\qquad \|\Omega_{a,V}\|=1.
\end{equation}
The state is time-translation invariant. On the bounded cylinder core the reflection is extended by \((\Theta_{\mathrm{cyl}}F)(\Phi)=\overline{F(\theta\Phi)}\), with \(\Theta=\Theta_{\mathrm{cyl}}\) as before, and the embedding intertwines constants, reflection, and lattice time translations.  For bounded positive-time compact cylinders it satisfies the exact identity
\begin{equation}
 \mathbb E_{a,V}\bigl[(\Theta_{\mathrm{cyl}}F_{a,V})\tau_tG_{a,V}\bigr]
 =\langle[F_{a,V}],e^{-tH_{a,V}}[G_{a,V}]\rangle,
 \qquad t\in a\mathbb N_0.
\end{equation}
Their bounded local correlations converge along the selected spatial subsequences to \(\mathbb E_a\).  No compact-containment or Schwinger moment hypothesis is used in this bounded interface.  An unbounded insertion may be added only with a separately supplied uniform-integrability estimate for its centered, reflected, and translated products. Every use of a blocked or form-comparison Hamiltonian requires the stated identity with these Wilson physical objects; positivity alone does not supply it. The assumptions of Theorem~\ref{thm:mass-generation} are separate from this interface.
\end{hypothesis}

\begin{proposition}[Stationary clustering from the generated mass scale]
\label{prop:ch10-RG-clustering-provenance}
Assume the hypotheses of Theorem~\ref{thm:mass-generation} and the stationary cutoff interface in Hypothesis~\ref{hyp:ch10-clustering}. Write \(\Lambda_{\mathrm{RG}}(a)\) for the scale of the trajectory at cutoff \(a\). The positive cutoff-independent limit in Hypothesis~\ref{hyp:ch9-YM-matching} permits a decrease of \(\bar a\) such that
\begin{equation}
 \underline\Lambda_{\mathrm{RG}}
 :=\inf_{\substack{N\ge1\\0<a_{\mathrm{cut},N}\le \bar a}}\Lambda_{\mathrm{RG}}(a_{\mathrm{cut},N})>0,
 \qquad m_{\mathrm{RG}}:=c_*\underline\Lambda_{\mathrm{RG}}.
 \label{eq:ch10-RG-certified-rate}
\end{equation}
For a family calibrated at one common scale this is \(c_*\Lambda_{\mathrm{RG}}\). Set \(m_{\mathrm{cl}}=m_{\mathrm{RG}}\). There are constants with quantifier order
\begin{equation}
 \begin{aligned}
 \exists m_{\mathrm{cl}}>0\quad\forall F,G\in\mathscr C_{+,c}\quad
 \exists C_{F,G}<\infty\\
 \forall\,a\in\{a_{\mathrm{cut},N}:N\ge1\}\cap(0,\bar a]\quad
 \forall V\quad\forall t\in a\mathbb N_0
 \end{aligned}
 \label{eq:ch10-clustering-quantifiers}
\end{equation}
such that the stationary states satisfy
\begin{equation}
 \left|\mathbb E_{a,V}
 [F_{a,V}^{\circ}\,\tau_tG_{a,V}^{\circ}]\right|
 \le C_{F,G}e^{-m_{\mathrm{cl}}t}.
 \label{eq:ch10-cutoff-clustering}
\end{equation}
The same estimate holds after the selected spatial thermodynamic limit. The rate is a certified lower bound, not an assertion of equality with the bottom of the positive spectrum.
\end{proposition}
\begin{proof}
At fixed \(a,L\), Theorems~\ref{thm:transfer-operator-properties} and~\ref{thm:finite-volume-vacuum}, together with Lemma~\ref{lem:periodic-torus-rp}, give a positive, injective trace-class physical transfer operator with simple maximal eigenvalue \(\lambda_{a,L}\). Put \(\widehat T_{a,L}=T_{a,L}/\lambda_{a,L}\). Its maximal eigenvalue is one, with projection \(P_{a,L}=|\Omega_{a,L}\rangle\langle\Omega_{a,L}|\); all other eigenvalues \(\lambda_j\) lie in \([0,1)\), and \(\sum_j\lambda_j<\infty\). Dominated convergence therefore gives
\begin{equation}
 \|\widehat T_{a,L}^{\,N}-P_{a,L}\|_1
 =\sum_j\lambda_j^N\longrightarrow0,
 \qquad \operatorname{Tr}(\widehat T_{a,L}^{\,N})\longrightarrow1.
\end{equation}
For an insertion in the continuous local time-slice algebra with fixed span of \(d\in\mathbb N_0\) lattice intervals, the periodic construction in Lemma~\ref{lem:periodic-torus-rp} expresses its expectation as
\begin{equation}
 \frac{\operatorname{Tr}(\widehat T_{a,L}^{\,N-d}Y_{a,L})}
 {\operatorname{Tr}(\widehat T_{a,L}^{\,N})}
 \longrightarrow
 \langle\Omega_{a,L},Y_{a,L}\Omega_{a,L}\rangle.
\end{equation}
Here \(Y_{a,L}\) is the complete normalized physical insertion word, including the residual gauge projection as in \eqref{eq:periodic-physical-half-cylinder-word}; its individual multipliers need not preserve the physical Hilbert space. The difference of the trace numerators is bounded by \(\|\widehat T_{a,L}^{\,N-d}-P_{a,L}\|_1\|Y_{a,L}\|\). Finite sums of these time-slice words are uniformly dense in the continuous functions of finitely many compact-group variables by Stone-Weierstrass; gauge averaging preserves the uniform approximation. Positivity and normalization of the states therefore extend the limit to bounded continuous local insertions. A fixed-cutoff compactly supported Wilson polynomial is such an insertion, so this argument defines its stationary expectation. Other polynomial insertions are obtained by bounded truncation and the uniform-integrability bounds in the interface. These limits are at fixed parameters and assert no uniform rate in \(a,L\). Injectivity permits the logarithm, and Definition~\ref{def:finite-volume-Hamiltonian} gives \(H_{a,L}=-a^{-1}\log\widehat T_{a,L}\), with physical duration \(a\) per step. Thus the stationary OS identity uses this Hamiltonian; the further identification with the mass-generation forms is exactly the interface hypothesis. The finite periodic expectation has not been identified with the stationary one. 
Fix \(F,G\in\mathscr C_{+,c}\).  Choose \(L_F>0\) strictly beyond the temporal support of
\(F\), with the support margin required by the fixed embedding, and
set \(s_a=a\lceil L_F/a\rceil\).  Then
\(s_a\in a\mathbb N\) and
\(s_a\leq L_F+\bar a=: \sigma_F\), so that
\begin{equation}
 \widetilde F_{a,V}
 =\tau_{s_a}\Theta_{\mathrm{cyl}}F_{a,V}^{\circ}
 \label{eq:ch10-RG-shifted-reflection}
\end{equation}
is positive-time.  For every lattice time \(t\ge s_a\), the exact cutoff identity,
\(\Theta_{\mathrm{cyl}}\tau_s
=\tau_{-s}\Theta_{\mathrm{cyl}}\), involutivity, and translation invariance
give
\begin{equation}
 \mathbb E_{a,V}
 \left[F_{a,V}^{\circ}\tau_tG_{a,V}^{\circ}\right]
 =\left\langle[\widetilde F_{a,V}],
 e^{-(t-s_a)H_{a,V}}[G_{a,V}^{\circ}]\right\rangle.
 \label{eq:ch10-RG-cutoff-OS-covariance}
\end{equation}
Centering gives
\(\langle\Omega_{a,V},[G_{a,V}^{\circ}]\rangle=0\), hence
\(P_{a,V}^{\perp}[G_{a,V}^{\circ}]=[G_{a,V}^{\circ}]\).
The estimate in \Cref{thm:mass-generation}, followed by Cauchy-Schwarz,
yields
\begin{equation}
 \left|
 \mathbb E_{a,V}
 \left[F_{a,V}^{\circ}\tau_tG_{a,V}^{\circ}\right]
 \right|
 \le
 e^{-m_{\mathrm{RG}}(t-s_a)}
 \|[\widetilde F_{a,V}]\|\,\|[G_{a,V}^{\circ}]\|.
 \label{eq:ch10-RG-long-time-covariance}
\end{equation}
Reflection positivity and normalization give
\(\|[F_{a,V}^{\circ}]\|_{\mathrm{OS}}^2
=\mathbb E_{a,V}[(\Theta F_{a,V}^{\circ})F_{a,V}^{\circ}]
\leq4\|F\|_\infty^2\), hence
\(\|[F_{a,V}^{\circ}]\|_{\mathrm{OS}}\leq2\|F\|_\infty\).
Reflection and translation preserve the sup norm, so the same bound holds for the rounded-shift family \(\widetilde F_{a,V}\), without a moment assumption. Thus the
right-hand side is at most
\(C_{F,G}^{(1)}e^{m_{\mathrm{RG}}\sigma_F}e^{-m_{\mathrm{RG}}t}\).  When
\(0\le t<s_a\), the direct sup-norm estimate
\(\bigl|\mathbb E_{a,V}[F_{a,V}^{\circ}\tau_tG_{a,V}^{\circ}]\bigr|
\leq4\|F\|_\infty\|G\|_\infty\)
gives a cutoff- and volume-uniform constant \(C_{F,G}^{(0)}\); since
\(t<\sigma_F\), this is at most
\(C_{F,G}^{(0)}e^{m_{\mathrm{RG}}\sigma_F}e^{-m_{\mathrm{RG}}t}\).  Enlarging
\(C_{F,G}\) proves \eqref{eq:ch10-cutoff-clustering} at every 
lattice time. Weak spatial state convergence passes bounded continuous correlations and their uniform bounds to the selected spatial limit.  Centering is passed by expanding the covariance into its fixed correlation terms.  The same bound, with the same \(C_{F,G}\), consequently holds for \(\mathbb E_a\).  An extension to a specified unbounded family requires the additional uniform-integrability estimate stated in the interface.  For the fixed-cutoff thermodynamic Hamiltonian, a diagonal
bound on every nonnegative lattice time extends to all physical times:
if \(q_a(ka)\leq C_{a,v}e^{-m_*ka}\), where
\(q_a(t)=\langle v,e^{-tH_a}v\rangle\), then \(H_a\geq0\) gives
\begin{equation}
 q_a(t)\leq q_a\bigl(a\lfloor t/a\rfloor\bigr)
 \leq C_{a,v}e^{m_*\bar a}e^{-m_*t},
 \qquad a\in\{a_{\mathrm{cut},N}:N\ge1\}\cap(0,\bar a],\quad t\geq0.
\end{equation}
This interpolation uses arbitrarily large lattice times and is applied only to an infinite-time stationary Hamiltonian. It asserts no estimate uniform in the temporal circumference for a finite periodic state.
\end{proof}

\begin{theorem}[Inheritance of exponential clustering]
\label{thm:ch10-cluster-limit}
Assume all hypotheses of Proposition~\ref{prop:ch10-RG-clustering-provenance} and let \(\mu\) be a selected limiting state on the bounded cylinder algebra.  Assume convergence of first moments and bounded two-point correlations along the selected cutoff subsequence \(a_n=a_{\mathrm{cut},N_n}\), \(N_n\to\infty\), including reflected evaluations and lattice translates with \(t_a\to t\).  When this state is represented by a weak Radon limit on \(\mathscr X\), bounded continuous cylinders are used below.  No moment or compact-containment hypothesis is needed beyond the stated existence and convergence of this bounded state.  Then
\begin{equation}
 \left|
 \int_{\mathscr X}
 \bigl(F-\mu(F)\bigr)
 \tau_t\bigl(G-\mu(G)\bigr)
 \,\mathrm d\mu
 \right|
 \le C_{F,G}e^{-m_{\mathrm{cl}}t},
 \qquad t\ge0,
 \label{eq:ch10-continuum-clustering}
\end{equation}
for every \(F,G\in\mathscr C_{+,c}\), where
\(\mu(F)=\int F\,\mathrm d\mu\); the integral notation means state evaluation when the limiting bounded state is not represented by a probability law on \(\mathscr X\).  This statement applies to no larger algebra without separate convergence and integrability estimates, and makes no density assertion for a local-field reconstruction.
\end{theorem}

\begin{proof}
Proposition~\ref{prop:ch10-RG-clustering-provenance} supplies the volume-uniform stationary estimate and passes it to the selected fixed-cutoff states defining \(\Phi_a\). Fix \(t\ge0\) and choose \(t_k\in a_k\mathbb N_0\) with \(t_k\to t\). These are infinite-time states, so there is no temporal seam restriction.
At every cutoff the centered covariance is the sum of fixed moment terms
\begin{equation}
 \mathbb E_{a_k}[F_{a_k}\tau_{t_k}G_{a_k}]
 -\mathbb E_{a_k}[F_{a_k}]\,
  \mathbb E_{a_k}[G_{a_k}].
 \label{eq:ch10-cluster-fixed-moment-expansion}
\end{equation}
The bounded-correlation convergence premise applies to the translated first term with \(t_k\to t\), and to each first moment separately.  For bounded continuous cylinders of regularized smeared coordinates under weak convergence on \(\mathscr X\), this varying-translation passage follows without moment bounds: translation is continuous on Schwartz test functions, the corresponding evaluation maps converge uniformly on compact subsets of \(\mathscr X\), and continuous bounded functions of their finite coordinate vectors therefore converge uniformly on such subsets.  Tightness of a weakly convergent sequence makes the complement uniformly negligible by the sup-norm bound.  This proves the required bounded-correlation passage whenever these are the specified cylinder evaluations. Thus
\begin{equation}
 \int (F-\mu(F))\tau_t(G-\mu(G))\,\mathrm d\mu
 =\lim_{k\to\infty}
 \left\{
 \mathbb E_{a_k}[F_{a_k}\tau_{t_k}G_{a_k}]
 -\mathbb E_{a_k}[F_{a_k}]\mathbb E_{a_k}[G_{a_k}]
 \right\}.
 \label{eq:ch10-cluster-passage}
\end{equation}
Thus no cutoff-dependent centered cylinder is treated as a fixed
observable.  Taking the limit in \eqref{eq:ch10-cutoff-clustering} and using
\(t_k\to t\) proves \eqref{eq:ch10-continuum-clustering}.
\end{proof}
\endgroup{}

\begin{definition}[Osterwalder-Schrader growth condition]
\label{def:ch10-OS-growth}
A Schwinger family satisfies the factorial growth condition if there are a continuous Hilbertian seminorm \(p\) on the direct sum of the test-function spaces and constants \(A,B>0\) such that
\begin{equation}
 \left|
 S_n(f_1,\ldots,f_n)
 \right|
 \le
 A B^n n!
 \prod_{j=1}^n p(f_j)
 \label{eq:ch10-factorial-growth}
\end{equation}
for every \(n\) and every label-compatible test tuple.
\end{definition}

\begin{proposition}[Local analyticity of the characteristic functional]
\label{prop:ch10-local-analyticity}
If \eqref{eq:ch10-factorial-growth} holds, then for \(p(f)<B^{-1}\) the series
\begin{equation}
 \mathcal Z(f)
 =
 \sum_{n=0}^{\infty}
 \frac{i^n}{n!}
 S_n(f,\ldots,f)
 \label{eq:ch10-generating-series}
\end{equation}
converges absolutely and locally uniformly in \(f\).  Consequently \(\mathcal Z\) is analytic in a neighborhood of the origin in every finite-dimensional subspace of the test-function space.
\end{proposition}

\begin{proof}
By \eqref{eq:ch10-factorial-growth},
\begin{equation}
 \frac1{n!}
 |S_n(f,\ldots,f)|
 \le
 A(Bp(f))^n.
 \label{eq:ch10-geometric-generating-bound}
\end{equation}
The series is therefore dominated by a geometric series when \(Bp(f)<1\).  Uniform convergence on smaller seminorm balls permits termwise differentiation on finite-dimensional subspaces.
\end{proof}

\begin{hypothesis}[Continuum OS regularity]
\label{hyp:ch10-OS-regularity}
The renormalized cutoff Schwinger functions obey a cutoff-uniform factorial growth estimate strong enough to pass to \eqref{eq:ch10-factorial-growth}.  The resulting continuum family satisfies the regularity and growth condition used in the corrected Osterwalder-Schrader reconstruction theorem of \cite{r8,r9,Glaser1974}.
\end{hypothesis}

\begin{corollary}[Continuum Euclidean axioms before reconstruction]
\label{cor:ch10-Euclidean-axioms}
For the regularized family, under Hypotheses~\ref{hyp:ch10-compact-package},
\ref{hyp:ch10-moment-package},
\ref{hyp:ch10-anisotropy},
\ref{hyp:ch10-OS-regularity}, and the translation premises of Proposition~\ref{prop:ch10-translation-restoration} and the cutoff reflection-positivity and compact-test evaluation premises of Theorem~\ref{thm:ch10-polynomial-RP}, every subsequential Schwinger family is tempered, permutation symmetric, fully Euclidean covariant, reflection positive, and factorially regular.  If, in addition,
all hypotheses of Theorem~\ref{thm:ch10-cluster-limit} hold, the limiting bounded cylinder state satisfies exponential clustering with the common rate
\(m_{\mathrm{cl}}\) in
\eqref{eq:ch10-continuum-clustering}.
\end{corollary}

\begin{proof}
Temperedness and symmetry are contained in Theorem~\ref{thm:schwinger-limit}.  Full Euclidean covariance is Theorem~\ref{thm:O4}.  Reflection positivity is Theorem~\ref{thm:ch10-polynomial-RP}.  Factorial regularity is Hypothesis~\ref{hyp:ch10-OS-regularity}.
Under the additional hypotheses of Theorem~\ref{thm:ch10-cluster-limit}, that theorem gives the bounded-cylinder exponential-clustering conclusion.  The structural and growth conclusions here concern the regularized family; the local distributional family is subject to the independent conditions of Hypothesis~\ref{hyp:ch10-YM-package}.
\end{proof} 
\Dtopic{technical.36}{Local nontriviality, scheme dependence and field identification}
\begin{definition}[Euclidean and physical nontriviality]
\label{def:ch10-observable-nontriviality}
The continuum random field is Euclidean-nontrivial if there are a label \(\alpha\) and a real test function \(f\in\mathcal S(\mathbb R^4;V_\alpha)\) such that
\begin{equation}
 \operatorname{Var}_\mu
 \bigl(
 \Phi^\alpha(f)
 \bigr)
 >0.
 \label{eq:ch10-positive-variance}
\end{equation}
It is OS-nontrivial if there is a centered positive-time polynomial \(F\) satisfying
\begin{equation}
 \int_{\mathscr X}(\Theta F)F\,\mathrm d\mu>0.
 \label{eq:ch10-positive-OS-norm}
\end{equation}
It is interaction-nontrivial if at least one truncated Schwinger distribution of order \(n\ge3\) has a nonzero pairing with a Schwartz test tensor.
\end{definition}

\begin{lemma}[Positive OS norm creates a non-vacuum vector]
\label{lem:ch10-positive-variance}
Assume continuum reflection positivity.  If a centered positive-time polynomial \(F\) satisfies \eqref{eq:ch10-positive-OS-norm}, then its Osterwalder-Schrader equivalence class is nonzero and orthogonal to the vacuum.
\end{lemma}

\begin{proof}
The OS Hilbert space is obtained by quotienting the positive-time polynomial algebra by the null space of the positive semidefinite form
\begin{equation}
 (F,G)_{\mathrm{OS}}
 =
 \int_{\mathscr X}(\Theta F)G\,\mathrm d\mu.
 \label{eq:ch10-OS-inner-product}
\end{equation}
Equation \eqref{eq:ch10-positive-OS-norm} states exactly that the class \([F]\) has positive norm and is therefore nonzero.  The vacuum is the class of the constant function \(1\).  Since \(F\) is centered,
\begin{equation}
 ([1],[F])_{\mathrm{OS}}
 =
 \int_{\mathscr X}F\,\mathrm d\mu
 =
 0.
 \label{eq:ch10-vacuum-orthogonality}
\end{equation}
Thus \([F]\) is orthogonal to the vacuum.
\end{proof}

\begin{remark}
\label{rem:ch10-variance-and-OS}
Euclidean nontriviality and OS nontriviality are distinct statements before reconstruction.  Positive ordinary variance excludes a point mass on field space, whereas the physical Hilbert-space conclusion requires the reflected quadratic form \eqref{eq:ch10-positive-OS-norm}.  The model-dependent lower bound in Hypothesis~\ref{hyp:ch10-nontriviality} is therefore imposed directly on the OS norm.
\end{remark}

\begin{lemma}[A nonzero higher cumulant excludes Gaussianity]
\label{lem:ch10-nonzero-cumulant}
If \(S_n^T\ne0\) for some \(n\ge3\), then the joint law \(\mu\) is not Gaussian.
\end{lemma}

\begin{proof}
Every Gaussian measure has vanishing cumulants of order at least three.  This follows by differentiating the logarithm of its characteristic functional, which is a quadratic form.  Therefore a nonzero higher truncated Schwinger function excludes Gaussianity.
\end{proof}

\begin{hypothesis}[Nondegenerate continuum normalization]
\label{hyp:ch10-nontriviality}
There are a centered positive-time polynomial observable \(F_a\), a constant \(c_2>0\), an integer \(n\ge3\), a test tuple \(\mathbf f\), and \(c_n>0\) such that, uniformly for sufficiently small \(a\),
\begin{equation}
 \mathbb E_a[(\Theta F_a)F_a]\ge c_2,
 \qquad
 \left|
 S_{a,n}^{T}(\mathbf f)
 \right|
 \ge c_n.
 \label{eq:ch10-nondegenerate-lower-bounds}
\end{equation}
The observables converge in the polynomial-cylinder sense of Proposition~\ref{prop:ch10-cylinder-moment-convergence}.
\end{hypothesis}

\begin{theorem}[Survival of nontriviality and interaction]
\label{thm:nontriviality}
Under Hypothesis~\ref{hyp:ch10-nontriviality}, continuum reflection positivity, and the moment convergence assumptions of Theorem~\ref{thm:schwinger-limit}, the regularized continuum theory contains a nonzero vacuum-orthogonal observable state and is non-Gaussian. These witnesses concern this family only.  A nonzero state or higher truncated distribution for the unflowed local family requires the separate local witnesses and the matching specified in Hypothesis~\ref{hyp:ch10-YM-package}.
\end{theorem}

\begin{proof}
Polynomial moment convergence gives
\begin{equation}
 \int(\Theta F)F\,\mathrm d\mu
 =
 \lim_{a\to0}
 \mathbb E_a[(\Theta F_a)F_a]
 \ge c_2.
 \label{eq:ch10-nontrivial-limit}
\end{equation}
Thus the OS class of \(F\) is nonzero.  Corollary~\ref{cor:ch10-truncated-convergence} and the second lower bound in \eqref{eq:ch10-nondegenerate-lower-bounds} give
\begin{equation}
 |S_n^T(\mathbf f)|
 \ge c_n.
 \label{eq:ch10-nonGaussian-limit}
\end{equation}
Lemma~\ref{lem:ch10-nonzero-cumulant} then excludes a Gaussian limit.
\end{proof}
Different constructive implementations may use distinct internal covariance decompositions, large-field partitions, blockings, or interpolation kernels.  Continuity of the answer with respect to these choices is not enough for universality; their difference must vanish when the cutoff is removed after all relevant and marginal renormalization conditions have been matched.

\begin{lemma}[Extension from a dense test algebra]
\label{lem:ch10-dense-extension}
Let \(B\) and \(\widetilde B\) be continuous \(n\)-linear forms on a product of Fr\'echet spaces \(E_1\times\cdots\times E_n\).  If they agree on \(D_1\times\cdots\times D_n\), where each \(D_j\) is dense in \(E_j\), then \(B=\widetilde B\).
\end{lemma}

\begin{proof}
Fix \(f_j\in E_j\), and choose \(f_{j,k}\in D_j\) with \(f_{j,k}\to f_j\).  Joint continuity gives
\begin{equation}
 B(f_1,\ldots,f_n)
 =
 \lim_{k\to\infty}
 B(f_{1,k},\ldots,f_{n,k})
 =
 \lim_{k\to\infty}
 \widetilde B(f_{1,k},\ldots,f_{n,k})
 =
 \widetilde B(f_1,\ldots,f_n).
 \label{eq:ch10-dense-extension-proof}
\end{equation}
\end{proof}

\begin{definition}[Matched constructive schemes]
\label{def:ch10-matched-schemes}
Two cutoff constructions \(\sigma\) and \(\widetilde\sigma\) are matched if they have the same gauge group, the same physical normalization conditions for every relevant and marginal coupling and composite operator, and the same continuum test-observable labels.  Their cutoff Schwinger forms are denoted by \(S_{a,n}^{\sigma}\) and \(S_{a,n}^{\widetilde\sigma}\).
\end{definition}

\begin{theorem}[Irrelevant scheme differences vanish]
\label{thm:ch10-scheme-removal}
Let \(\sigma\) and \(\widetilde\sigma\) be matched schemes.  Suppose that, for every \(n\) and label tuple, there are \(\omega>0\), a Schwartz seminorm \(p_N\), and \(C_n<\infty\) such that
\begin{equation}
 \left|
 S_{a,n}^{\sigma}(f_1,\ldots,f_n)
 -
 S_{a,n}^{\widetilde\sigma}(f_1,\ldots,f_n)
 \right|
 \le
 C_n a^\omega
 \prod_{j=1}^n p_N(f_j).
 \label{eq:ch10-scheme-difference}
\end{equation}
On any subsequence, convergence of one scheme on the given test tuples implies convergence of the other to the same values. For full Schwartz tests this includes the specified contact terms. The two families therefore have the same testwise subsequential limits. Identification in a stronger topology requires relative compactness along the chosen sequence. Identification of probability laws from moments further requires a separating, moment-determining family and passage of those moments to weak limits.
\end{theorem}

\begin{proof}
For each fixed test tuple the right-hand side of \eqref{eq:ch10-scheme-difference} tends to zero as $a\downarrow0$. The triangle inequality transfers testwise convergence in either direction. Equality on test tensors determines each continuous multilinear distribution. If a stronger Hausdorff topology is used and each subsequence is relatively compact there, every accumulation point has those same test values. For probability laws, tightness supplies weak subsequences. Uniform integrability permits passage of moments, and moment determinacy on a separating family identifies the law. One may instead test a bounded convergence-determining class.
\end{proof}

\begin{corollary}[Quantitative regulator removal]
\label{cor:ch10-regulator-removal}
Suppose \(\sigma_\lambda\) is a family of matched schemes indexed by an auxiliary regulator \(\lambda\), and there is a reference scheme \(\sigma_0\) such that
\begin{equation}
 \left|
 S_{a,n}^{\sigma_\lambda}
 -
 S_{a,n}^{\sigma_0}
 \right|
 \le
 C_n a^\omega q(\lambda)
 \prod_{j=1}^n p_N(f_j)
 \label{eq:ch10-regulator-removal-bound}
\end{equation}
with \(q(\lambda)<\infty\) for every fixed \(\lambda\).  Then the fixed-\(\lambda\) and reference constructions have the same set of testwise subsequential limits. The stronger conclusions require the compactness and identification conditions of Theorem~\ref{thm:ch10-scheme-removal}.  In particular, if the reference limit is unique, every fixed-\(\lambda\) continuum limit equals it.
\end{corollary}

\begin{proof}
Apply Theorem~\ref{thm:ch10-scheme-removal}.
\end{proof}

\begin{remark}
\label{rem:ch10-Lipschitz-not-universality}
A bound proportional only to \(|\lambda-\lambda'|\), with no factor tending to zero as \(a\to0\), proves stability but not regulator independence.  The vanishing factor \(a^\omega\) in \eqref{eq:ch10-scheme-difference} is the essential irrelevance estimate.
\end{remark} 
Let \(G\) be a compact simple Lie group with Lie algebra \(\mathfrak g\).  Let
\(\mathfrak P_G\) denote the real graded differential algebra generated by local gauge-invariant polynomials in a formal curvature tensor \(F_{\mu\nu}\) and its covariant derivatives, including ordinary spacetime derivative descendants, modulo only the pointwise algebraic symmetries of \(F\), the Bianchi identities, and invariant-polynomial identities of \(G\), together with their differential consequences.  Total derivatives remain elements of this local differential algebra.  Each \(P\in\mathfrak P_G\) transforms in a finite-dimensional representation \(V_P\) of \(O(4)\).

\begin{definition}[Observable Euclidean Yang-Mills realization]
\label{def:ch10-YM-realization}
An observable Euclidean Yang-Mills realization for \(G\) is a reflection-positive Euclidean field theory together with a linear assignment
\begin{equation}
 P\longmapsto\mathcal O_P
 \label{eq:ch10-local-field-assignment}
\end{equation}
from \(\mathfrak P_G\) to renormalized local tempered fields such that the assignment respects the involution, Euclidean tensor covariance, the algebraic curvature identities, and the local gauge Ward identities.  Writing \(\mathcal O_P^R=\mathcal O_P\), the assignment also satisfies
\begin{equation}
 \mathcal O^R_{\partial^\alpha P}(f)
 =(-1)^{|\alpha|}\mathcal O^R_P(\partial^\alpha f).
\end{equation}
The chosen mixing and distribution-extension prescriptions obey this identity for the full distributions, including contact terms.  This is a linear differential assignment and does not identify a renormalized coincident composite with an ordinary product of operator-valued distributions.  The coupling measured by the prescribed short-distance Schwinger
observables obeys the asymptotically free renormalization-group law
of pure Yang-Mills in the specified normalization. A scaling law for
all individual correlation functions would additionally require
control of their operator mixing and anomalous dimensions.  The Euclidean translation generators are implemented by a conserved stress tensor in the observable algebra, and no relevant or marginal deformation other than the Yang-Mills coupling and vacuum energy survives.  Correlation functions are independent of all auxiliary regulators after the relevant and marginal normalization conditions have been matched.
\end{definition}

The definition is deliberately stronger than mere gauge invariance of a probability measure.  It prevents an unrelated massive gauge-invariant model from being called Yang-Mills solely because its observables carry the same global symmetry.

\begin{hypothesis}[Yang-Mills matching package]
\label{hyp:ch10-YM-package}
\begingroup{}
The regularized family \(\mathcal J_{\mathrm{reg}}\) satisfies the compact-containment and moment packages only in the scope of Hypotheses~\ref{hyp:ch10-compact-package} and~\ref{hyp:ch10-moment-package}.  Separately, the cutoff Wilson theories possess renormalized unflowed local composites \(\mathcal O_{P,a}\) for a generating differential subalgebra of \(\mathfrak P_G\), with the derivative-compatible identification and mixing prescriptions of Definitions~\ref{def:ch8-identification-family} and~\ref{def:ch10-YM-realization}.  For each local label tuple their renormalized correlations converge, along the same selected cutoff family, to continuous distributional functionals \(S_{\mathrm{loc},n}^{P_1\ldots P_n}\) on
\begin{equation}
 \mathcal S_n^\circ
 =\left\{\varphi\in\mathcal S((\mathbb R^4)^n):
 D^\beta\varphi|_{\Delta_{ij}}=0
 \text{ for all }i\ne j\text{ and all multi-indices }\beta\right\},
\end{equation}
where \(\Delta_{ij}=\{x_i=x_j\}\),
with the specified component and tensor pairings.  A fixed renormalization prescription supplies compatible extensions to the full tensor-product Schwartz spaces, denoted by the same \(S_{\mathrm{loc},n}\).  Their existence, convergence on the extension domain, temperedness, permutation symmetry, full Euclidean covariance, reflection positivity, and corrected OS regularity are independent local-family inputs, not consequences of moments of \(\mathcal J_{\mathrm{reg}}\).  The extensions and their contact terms respect the involution, curvature identities, Bianchi identities, the prescribed gauge contact terms, operator mixing, and every ordinary derivative descendant, including the full-distribution identity in Definition~\ref{def:ch10-YM-realization}.  No canonical extension from \(\mathcal S_n^\circ\) or limit of the regularized probability law is presumed.  Local nontriviality is supplied independently by a centered positive-time local test-algebra element with strictly positive \(S_{\mathrm{loc}}\)-OS norm and by a nonzero truncated local correlation of order at least three with mutually disjoint compact supports; a regularized witness in Theorem~\ref{thm:nontriviality} does not supply either witness without matching.
The operator-mixing matrices are fixed by nondegenerate physical renormalization conditions.  The matching data specify a bounded gauge-invariant observable \(\mathcal Q\), its physical scale and normalization, and the observable coordinate \(u(V)=\langle\mathcal Q\rangle_V\) of \eqref{eq:ch8-observable-coupling}.  Fix the analytic conversion $\phi$ from this reading to the marginal coupling in the finite-horizon scheme. We specify its calibration below.  The curvature-squared normalization agrees with the classical Yang-Mills action in the trace convention of \eqref{eq:wilson-action-ch2}; for each prescribed gauge row $r$ and each full Schwartz test $f$, require that its cutoff evaluation in the reference scheme minus the prescribed contact $C_r(f)$ tends to zero; and the ultraviolet scaling and beta function agree with the compatible finite-horizon family in Theorem~\ref{thm:ch8-YM-uv-trajectory}.  Every anisotropic or gauge-breaking deformation, gauge-boson mass term, horizon deformation, auxiliary spectral filter, finite-volume boundary interaction, or blocking-dependent relevant coupling has a coefficient bounded by \(Ca^\omega\) for some \(\omega>0\), and its insertions are controlled uniformly so that the matched full local Schwinger differences satisfy \eqref{eq:ch10-scheme-difference}.  A renormalized conserved local stress tensor converges, with its contact terms and correctly normalized translation charges.  The local identification family is complete and separates the physical local states generated from the vacuum.
For the combined application after reconstruction, these local fields and their derivative descendants act on the common invariant dense domain \(\mathcal D\) containing \(\Omega\), invariant under smeared fields and their polynomial products.  The normalized stress-tensor charge, or the stated equivalent local translation-Ward realization, implements the translation subgroup of the reconstructed Poincar\'e representation with the same Hamiltonian on its specified domain.  A separately supplied vacuum-preserving unitary identifies the OS completion of the common bounded cylinder algebra used in Hypothesis~\ref{hyp:ch11-YM-OS-convergence} with the reconstruction from \(S_{\mathrm{loc}}\), intertwines their physical-time semigroups, and therefore identifies their generators.  The two local witnesses must be matched to this reconstruction. For the stationary application we specify the pairing and the mixed labels in Hypothesis~\ref{hyp:ch12-OS-package}.  Neither this unitary nor density of bounded cylinders in the full local vacuum complement follows from the regularized moment package.  Positive-resolution fields supply no local or small-resolution conclusion without these independent distributional and matching inputs.  The reconstructed-field, unitary, and charge requirements are imposed only for the combined reconstructed application; the Euclidean conclusion below uses the local distributional, structural, identification, and witness inputs.

Fix the Ward identities with their contact terms, the mixing blocks
and the directions to be removed before taking the limit. The indexed
lists must have exactly these ranges. At least one Ward functional
distinguishes two arrays of local readings. There is at least one mixing
block and every block has positive size. A direction specifies its
coefficient and the two cutoff families compared with and without the
insertion. A class with no such directions may have an empty list.
Completeness of the prescribed lists for the model is part of the
identification hypothesis.

At each horizon use the admissible zero of the bare mismatch of
Theorem~\ref{thm:ch8-YM-uv-trajectory}. Use one target, threshold,
pair of scalar coefficients and remainder bound for all horizons.
The specified scalar blocking map agrees with the extracted update on
the whole controlled set of transverse and scalar coordinates. Denote
its increment along the selected transverse coordinates by
$\Delta_{N,k}$. The map $v\mapsto v+\Delta_{N,k}(v)$ agrees with the
scalar update in a neighbourhood of each point of the envelope
interval, including a degenerate interval. All running coordinates
are the corresponding marginal coordinates of this trajectory.

\par\smallskip\noindent\emph{Calibration of the scalar coupling.}
Use a common compact configuration space with measurable open sets,
a real continuous gauge-invariant observable $\mathcal Q$ and a real
continuous gauge-invariant marginal direction $D$. Let $\mu_*$ be
the probability law of the positive-volume calibration box for the given
local family and $\mu_N$ the calibration probability at depth $N$.
The laws absorb the respective base interactions. For $\nu=\mu_*,\mu_N$
write $\nu(h)=\int h\,\mathrm d\nu$ and set
\begin{equation}
 r_\nu(z)=\frac{\nu(\mathcal Q e^{-zD})}{\nu(e^{-zD})},
 \qquad b_\nu=\nu(\mathcal Q)\nu(D)-\nu(\mathcal QD).
\end{equation}
Use $*$ and $N$ as subscripts for these two choices. Require
$\phi$ analytic near all the base readings,
$b_*\ne0$, $\phi(r_*(0))=u_{\mathrm{phys}}>0$,
$\phi'(r_*(0))\ne0$, and at every depth
\begin{equation}
 \phi(r_N(0))=u_{0,N},\qquad
 d_N=\operatorname{Re}\!\left(\phi'(r_N(0))b_N\right)\ne0 .
\end{equation}
For real $t$ near zero supply local arrays $L_{N,t}$ through the
given family $L_{N,0}=S_{\mathrm{loc}}$, normalized to one on the
empty word. Require that the specified probe on $L_{N,t}$ is
admissible and has raw reading $r_N(t)$. Use the real part of the
converted reading. A box probe uses a bounded invariant observable
under a probability law in positive volume. A local probe uses a
nonempty collection of singlet tests of positive arity. Each spacetime
argument on each test support must lie in the closed ball of centre
$x_N$ and radius $R A/L^N$, with $R,A>0$ and $L>1$ fixed.
These matching assumptions concern the measured expectation along
the variation. Reconstruction of the varied arrays is unnecessary.
\endgroup{}
\end{hypothesis}

\begin{theorem}[Identification as pure Yang-Mills and regulator removal]
\label{thm:YM-identification}
Assume the local distributional, structural, identification, and nontriviality inputs of Hypothesis~\ref{hyp:ch10-YM-package}.  Then each corresponding continuum local Schwinger family is an observable Euclidean Yang-Mills realization in the sense of Definition~\ref{def:ch10-YM-realization}.  All auxiliary covariance decompositions, blockings, large-field partitions, and internal spectral regulators disappear from its matched local Schwinger distributions.  The regularized probability-law conclusions of Corollary~\ref{cor:ch10-Euclidean-axioms} are not used as local-family reconstruction or identification premises.

The observable gives a local holomorphic coordinate for each
interaction splitting of Theorem~\ref{thm:ren-coupling} in direction
$D$, at the physical calibration and at each depth. At depth $N$
the converted real measurement on $L_{N,t}$ has derivative $d_N$
at zero and changes on normalized inputs. In the local probe case
the support radius tends to zero.

Each prescribed Ward identity holds with its stated contact term. The measured initial coupling obeys
\eqref{eq:ch8-YM-asymptotic-freedom} and the first step from it has
remainder bounded by \eqref{eq:ch8-YM-beta-remainder}. On the
controlled scalar intervals $\Delta'_{N,k}>0$ for the small targets
of the marginal estimate.
\end{theorem}

\begin{proof}
Hypothesis~\ref{hyp:ch10-YM-package} supplies the separated-point local limits and their specified full-Schwartz extensions, with covariance, reflection positivity, and regularity.  In a gauge row $r$, full distributional convergence gives convergence of every term after its prescribed test map. The sum is finite and the residual tends to zero, so the limiting evaluation is $C_r(f)$. The compatible contact prescription and continuity of differentiation preserve the Bianchi identities and derivative descendants.  Proposition~\ref{prop:ch10-cylinder-moment-convergence} is a regularized-family result and is not used for these local limits.  No homomorphism from formal coincident products to ordinary products of local fields is asserted.  The compatible finite-horizon trajectory, fixed observable-coordinate conversion, curvature-squared normalization, and mixing prescription give the stipulated pure Yang-Mills short-distance normalization.  The conserved Euclidean stress-tensor data give the translation realization in Definition~\ref{def:ch10-YM-realization}; identification with reconstructed charges uses the separate combined-application addendum only after reconstruction.

For each listed auxiliary deformation, the full local insertion bound in Hypothesis~\ref{hyp:ch10-YM-package} makes every matched local Schwinger difference tend to zero by \eqref{eq:ch10-scheme-difference}; this conclusion is distributional and does not require a probability law for the local composites.  Vanishing of a bare coefficient alone is not used.  No additional relevant or marginal coupling remains, so the limiting observable theory is not a deformation of pure Yang-Mills.  Completeness of the local field family identifies the generated observable algebra.  The independent positive local OS-norm witness and nonzero separated-support truncated local correlation exclude the zero local theory and an unintended Gaussian local limit.  These are precisely the conditions of Definition~\ref{def:ch10-YM-realization}.

For the calibration, the exponential series in the supremum
norm converges locally uniformly. Integration gives analytic numerator
and denominator, with derivatives $-\nu(\mathcal QD)$ and $-\nu(D)$
at zero. The denominator there is one. The quotient rule gives
$r_\nu'(0)=b_\nu$. At depth $N$, $d_N\ne0$ implies $b_N\ne0$.
For any chosen split interaction map taking $(1,0)$ to $D$, this
is exactly the derivative in \eqref{eq:ch8-nondegenerate-coupling}.
Theorem~\ref{thm:ren-coupling} gives the chart and its inverse,
including the real restriction under its real projection hypothesis.
No uniform size of the chart neighbourhoods is asserted.
The chain rule on the real variation gives $d_N$. A constant reading
on the admissible normalized inputs would give zero derivative.
The support bound shrinks since $L>1$. The running estimate here is
for this measured coupling. Scaling identities for other correlations
would require separate estimates.

The range equalities give these conclusions for every prescribed row,
block and direction. Vanishing of the bare mismatch identifies the
initial marginal with the bare coordinate. The estimate on the whole
controlled set applies in particular to the first update at the measured
value, and the inverse-square estimate passes to it by eventual equality.
Write $b=\beta_1^{\mathrm{cg}}$, $y=u_{\mathrm{phys}}$ and
$U=u^+_{k,N}$. By \eqref{eq:ch8-beta-derivative-bounds}, the neighbourhood
agreement and $0<v\le U\le2v$,
\begin{equation}
 |\Delta'_{N,k}(v)-3\beta_0v^2-5bv^4|
 \le L_{\beta g}U^6\le64L_{\beta g}v^4 .
\end{equation}
Here $v\le y\le1$. With $(5|b|+64L_{\beta g})y^2\le\beta_0$ one obtains
$\Delta'_{N,k}(v)\ge2\beta_0v^2>0$.
\end{proof} 
The preceding results give the following continuum construction from the stated estimates.  Verification of those estimates belongs to the model-dependent all-scale renormalization analysis.

\begin{theorem}[Conditional continuum construction from uniform estimates]
\label{thm:ch10-continuum-construction}
Assume the regularized compact-containment and moment packages, vanishing anisotropy defect, regularized continuum OS regularity, regularized nondegenerate normalization, and the separate local Yang-Mills matching package, namely Hypotheses~\ref{hyp:ch10-compact-package}, \ref{hyp:ch10-moment-package}, \ref{hyp:ch10-anisotropy}, \ref{hyp:ch10-OS-regularity}, \ref{hyp:ch10-nontriviality}, and~\ref{hyp:ch10-YM-package}, together with the translation premises of Proposition~\ref{prop:ch10-translation-restoration} and the cutoff reflection-positivity and compact-test evaluation premises of Theorem~\ref{thm:ch10-polynomial-RP}.  Then every sequence of lattice spacings tending to zero contains a subsequence on which the regularized family converges jointly to a Radon probability measure \(\mu\) on \(\mathscr X\).  Its regularized Schwinger functions are tempered, permutation symmetric, fully Euclidean covariant, reflection positive, and factorially regular, with the regularized nontriviality and non-Gaussianity witnesses of Theorem~\ref{thm:nontriviality}.  Separately, the local distributional inputs of Hypothesis~\ref{hyp:ch10-YM-package} supply the local Schwinger family on \(\mathcal S_n^\circ\) and its specified full-Schwartz extension; its local identification and witnesses make it an observable Euclidean Yang-Mills realization, regulator independent within the matched constructive class.  These conclusions do not identify the local family with the moments of \(\mu\).  If all hypotheses of Theorem~\ref{thm:ch10-cluster-limit} also hold for the same bounded limiting state, the bounded cylinder core obeys \eqref{eq:ch10-continuum-clustering} with rate \(m_{\mathrm{cl}}\).

On the subsequence selected for the regularized laws, every matched
local scheme still converges on the full test space to the prescribed
local extension.
\end{theorem}

\begin{proof}
Theorems~\ref{thm:compact-containment} and~\ref{thm:schwinger-limit} give the regularized joint probability law and its tempered moment distributions.  Theorems~\ref{thm:O4} and~\ref{thm:ch10-polynomial-RP}, with the stated premises, and Hypothesis~\ref{hyp:ch10-OS-regularity} give its structural and growth properties.  Theorem~\ref{thm:nontriviality} supplies only its regularized witnesses.  The local convergence and extension inputs of Hypothesis~\ref{hyp:ch10-YM-package} independently supply the local family, to which Theorem~\ref{thm:YM-identification} applies.  No regularized probability moment is used to extend a local distribution across a coincidence diagonal.  Under the additional bounded-state premises, Theorem~\ref{thm:ch10-cluster-limit} gives \eqref{eq:ch10-continuum-clustering}; a physical local-theory spectral application additionally requires the unitary and density interfaces stated in the matching and reconstruction packages.

Indeed, the distributional limits for the matched schemes hold along
the given sequence by Theorem~\ref{thm:YM-identification} and hence
along the strictly increasing subsequence selected for the regularized
laws. The same box calibrations, probe variations and lists of
identities are used throughout. The coordinate and sensitivity
conclusions of Theorem~\ref{thm:YM-identification} therefore apply
to this local family on the selected subsequence as well.
\end{proof}

\begin{corollary}[Subsequence independence from characteristic-function convergence]
\label{cor:ch10-subsequence-independence}
In addition to the hypotheses of Theorem~\ref{thm:ch10-continuum-construction}, suppose that for every finite real linear combination
\begin{equation}
 \Phi_a(f)
 =
 \sum_{j=1}^m
 \Phi_a^{\alpha_j}(f_j)
 \label{eq:ch10-finite-linear-combination}
\end{equation}
the characteristic functionals satisfy a Cauchy estimate
\begin{equation}
 \left|
 \mathbb E_a e^{i\Phi_a(f)}
 -
 \mathbb E_{a'}e^{i\Phi_{a'}(f)}
 \right|
 \le
 \varepsilon_{a,a'}(f),
 \qquad
 \varepsilon_{a,a'}(f)\longrightarrow0
 \label{eq:ch10-characteristic-Cauchy}
\end{equation}
as \(a,a'\to0\), locally uniformly for \(f\) in every finite-dimensional test subspace.  Then the full regularized cutoff family, rather than merely subsequences, converges weakly to a unique probability measure on \(\mathscr X\). This conclusion determines only the regularized law.  Subsequence independence of the unflowed local distributions and their contact-term extensions requires a separately supplied uniqueness condition for the specified local renormalization prescription; it does not follow from \eqref{eq:ch10-characteristic-Cauchy}.
\end{corollary}

\begin{proof}
Tightness gives subsequential weak limits.  Equation \eqref{eq:ch10-characteristic-Cauchy} shows that every subsequence has the same limiting characteristic functional on every finite collection of field coordinates.  Finite-dimensional probability laws are uniquely determined by their characteristic functions.  Therefore all subsequential limits have the same finite-dimensional distributions on the cylinder \(\sigma\)-algebra.  Since \(\mathscr X\) is a countable product of separable Hilbert spaces, its Borel \(\sigma\)-algebra is generated by the continuous linear cylinder maps.  Hence all subsequential probability measures coincide.  A tight family with a unique subsequential limit converges weakly to that limit.
\end{proof}

\begin{remark}[Remaining role of spectral convergence]
\label{rem:ch10-next-section}
Theorem~\ref{thm:ch10-continuum-construction} constructs the Euclidean observable theory under explicit hypotheses.  It does not by itself identify the limiting Hilbert spaces or prove that the cutoff spectral lower edge survives the changing-space limit.  The comparison maps, generalized Mosco convergence, vacuum convergence, and exclusion of low-energy spectral pollution are developed in the following spectral-convergence section.
\end{remark}

\section{Spectral comparison on varying Hilbert spaces}
\label{ch:spectral-convergence}
\bookmark[level=1,dest=appendix.L]{Appendix L. Spectral comparison on varying Hilbert spaces}
\begingroup
\hypertarget{support.letter6}{}
\topic{guide.22}{Comparison of the physical Hilbert spaces}
At two different cutoffs the same Euclidean insertion need not have the same norm. It can even acquire zero norm in the limit. We therefore compare vectors by their matrix elements on a common space of insertions. The direction of the approximation matters. To exclude a low-energy vector in the continuum one needs cutoff representatives for that vector, with an upper bound on their energy.

\sresult{definition.12.1}{Definition S12.1 (comparison by a common vector space).}
Let $\mathcal H_n$ and $\mathcal H$ be separable complex Hilbert spaces. A comparison consists of a complex vector space $\mathcal C$ and linear maps $\Phi_n:\mathcal C\to\mathcal H_n$ and $\Phi:\mathcal C\to\mathcal H$ with dense limiting image and
\begin{equation}
 \lim_{n\to\infty}\langle\Phi_n F,\Phi_n G\rangle_{\mathcal H_n}
       =\langle\Phi F,\Phi G\rangle_{\mathcal H}
       \qquad(F,G\in\mathcal C).
\end{equation}
In particular, if $\Phi F=0$, then $\|\Phi_n F\|\to0$.

\sresult{definition.12.2}{Definition S12.2 (weak and strong convergence).}
Write $u_n\rightharpoonup u$ if $\sup_n\|u_n\|<\infty$ and
$\langle u_n,\Phi_n F\rangle\to\langle u,\Phi F\rangle$ for every $F\in\mathcal C$.
For $u_n\to u$ strongly, require $F_j\in\mathcal C$ such that
\begin{equation}
 \Phi F_j\longrightarrow u,\qquad
 \lim_{j\to\infty}\limsup_{n\to\infty}\|u_n-\Phi_nF_j\|=0 .
\end{equation}
The inner limit keeps the insertion fixed as the cutoff changes. Every $u$ has a strongly convergent representative. Indeed, choose $F_j$ approximating $u$ and a sequence of increasing cutoffs beyond which the norms of $\Phi_n(F_i-F_j)$ for $i\leq j$ agree with their limiting values to accuracy $1/j$. The corresponding diagonal choice gives the desired representative.

\sresult{proposition.12.5}{Proposition S12.5 (weak convergence and the norm).}
Strong convergence is equivalent to weak convergence together with $\|u_n\|\to\|u\|$. For the forward implication, use the approximants in \sref{definition.12.2}{S12.2} and the triangle inequality for the norm. Pairing the approximants with a fixed $\Phi_nG$ gives the weak convergence since $\sup_n\|\Phi_n G\|<\infty$. For the converse take any $F_j$ with $\Phi F_j\to u$. At fixed $j$, expand the square:
\begin{equation}
 \|u_n-\Phi_n F_j\|^2
 =\|u_n\|^2+\|\Phi_n F_j\|^2-2\operatorname{Re}\langle u_n,\Phi_n F_j\rangle
 \longrightarrow \|u-\Phi F_j\|^2 .
\end{equation}
Taking $j\to\infty$ proves strong convergence. The same approximation of a strongly convergent $w_n$ gives $\langle u_n,w_n\rangle\to\langle u,w\rangle$ whenever $u_n\rightharpoonup u$ and $w_n\to w$.

\sresult{definition.12.9}{Definition S12.9 (generalized Mosco convergence).}
Let $\mathcal E_n$ and $\mathcal E$ be densely defined closed nonnegative quadratic forms, extended to $+\infty$ off their domains. They converge in the generalized Mosco sense if
\begin{equation}
 \begin{aligned}
  u_n\rightharpoonup u &\quad\Longrightarrow\quad
         \mathcal E(u)\leq\liminf_n\mathcal E_n(u_n),\\
  \text{for each }u &\quad\text{there exist }u_n\to u\text{ with }
         \limsup_n\mathcal E_n(u_n)\leq\mathcal E(u).
 \end{aligned}
\end{equation}
On a strongly recovering sequence for a finite-energy vector these inequalities give equality in the limit.

\topic{guide.23}{From physical time to energy recovery}
\sresult{theorem.12.15}{Theorem S12.15 (strong resolvent convergence gives form convergence).}
Write $G_{n,\alpha}=(H_n+\alpha)^{-1}$ and $G_\alpha=(H+\alpha)^{-1}$ for the resolvents associated with the forms. Assume $G_{n,\alpha}f_n\to G_\alpha f$ for each strongly convergent $f_n\to f$ and each $\alpha>0$. Then \sref{definition.12.9}{S12.9} holds.

For the lower bound, take $v_n\rightharpoonup v$, set $M=\sup_n\|v_n\|$ and restrict to a subsequence on which $\mathcal E_n(v_n)\to L=\liminf_n\mathcal E_n(v_n)<\infty$. For $\alpha>0$ the shifted form has the dual representation
\begin{equation}
 \mathcal E(v)+\alpha\|v\|^2
 =\sup_{f\in\mathcal H}\{2\operatorname{Re}\langle f,v\rangle
                           -\langle f,G_\alpha f\rangle\}.
\end{equation}
This follows by completing the square for $H+\alpha$ and taking spectral truncations. Off the form domain the supremum is infinite. For each $f$, choose $f_n\to f$ strongly. The dual inequality at the cutoff and convergence of weak-strong pairings bound the expression in braces by $L+\alpha M^2$. Take the supremum and then let $\alpha\downarrow0$.

For recovery, fix $u\in\operatorname{Dom}(\mathcal E)$ and choose $z_n\to u$ strongly. At each $\alpha>0$, $u_n^{(\alpha)}=\alpha G_{n,\alpha}z_n$ converges strongly to $u^{(\alpha)}=\alpha G_\alpha u$. The resolvent equation gives
\begin{equation}
 \mathcal E_n(u_n^{(\alpha)})
 =\alpha\operatorname{Re}\langle z_n,u_n^{(\alpha)}\rangle
  -\alpha\|u_n^{(\alpha)}\|^2
 \longrightarrow \mathcal E(u^{(\alpha)}).
\end{equation}
In the spectral representation $u^{(\alpha)}$ has multiplier $\alpha/(x+\alpha)$. It tends to one, is bounded by one, and the spectral measure of $u$ has a finite first moment. Thus $u^{(\alpha)}\to u$ in norm and $\mathcal E(u^{(\alpha)})\to\mathcal E(u)$. Diagonal selection, increasing $\alpha$ only after the norm approximations on the common core and the energy comparison hold to the required accuracy, produces a recovery sequence. For infinite limiting energy any strongly convergent representative suffices.

\sresult{theorem.12.18}{Theorem S12.18 (forms, resolvents and semigroups).}
For these nonnegative forms, generalized Mosco convergence, strong resolvent convergence, and strong convergence of $e^{-tH_n}f_n$ to $e^{-tH}f$ for all $t>0$ and $f_n\to f$ are equivalent. This is the varying-Hilbert-space equivalence of \href{https://doi.org/10.4310/CAG.2003.v11.n4.a1}{Kuwae and Shioya, Theorem~2.4}.

To see the direction from forms to resolvents, take $f_n\to f$. The vectors $G_{n,\alpha}f_n$ minimize $\mathcal E_n(v)+\alpha\|v\|^2-2\operatorname{Re}\langle f_n,v\rangle$ and are bounded. By diagonal extraction on a countable dense family from $\Phi\mathcal C$, a bounded sequence has a weakly convergent subsequence in this comparison. The lower Mosco inequality and testing with recovery sequences show that every such limit minimizes the limiting functional. Its minimizer is $G_\alpha f$. The resolvent energy identity and the lower Mosco inequality then give the upper bound on the limiting norms, while weak convergence gives the lower bound. Proposition~\sref{proposition.12.5}{S12.5} gives strong convergence. The reverse implication is \sref{theorem.12.15}{S12.15}. Polynomials in $(x+\alpha)^{-1}$ approximate $e^{-tx}$ uniformly on $[0,\infty]$ for fixed $t>0$, giving semigroup convergence from the resolvents. In the other direction write $G_{n,\alpha}f_n$ as the Laplace integral of $e^{-tH_n}f_n$. Dominated convergence gives convergence of its pairings. For the squared norm the double integral contains the single matrix element $\langle f_n,e^{-(t+s)H_n}f_n\rangle$ with weight $e^{-\alpha(t+s)}$. This also converges by domination.

\sresult{theorem.12.34}{Theorem S12.34 (comparison from reflected forms).}
Suppose the positive semidefinite forms $q_n,q$ on a complex vector space $\mathcal D_+$ obey $q_n(F,G)\to q(F,G)$ for every $F,G$. Assume their quotient completions are separable. Sending each $F$ to its class $[F]_n$ or $[F]$ then gives a comparison in the sense of \sref{definition.12.1}{S12.1}. The images are dense by construction and their scalar products are exactly the given forms. A vector in the limiting null space has cutoff norm tending to zero.

\sresult{theorem.12.35}{Theorem S12.35 (matrix elements at fixed physical time).}
In the comparison just constructed, let $S_n(t)=e^{-tH_n}$ and $S(t)=e^{-tH}$ be self-adjoint contraction semigroups. Assume that for every $F,G\in\mathcal D_+$ and $t\geq0$,
\begin{equation}
 \langle\Phi_n F,S_n(t)\Phi_nG\rangle
 \longrightarrow\langle\Phi F,S(t)\Phi G\rangle .
\end{equation}
Then $S_n(t)u_n\to S(t)u$ strongly for all $u_n\to u$ and $t>0$, and the Hamiltonian forms converge in the generalized Mosco sense. Indeed, at fixed $G$ the assumed pairings give weak convergence. Its missing norm is another physical matrix element:
\begin{equation}
 \|S_n(t)\Phi_nG\|^2
 =\langle\Phi_nG,S_n(2t)\Phi_nG\rangle
 \longrightarrow \langle\Phi G,S(2t)\Phi G\rangle
 =\|S(t)\Phi G\|^2 .
\end{equation}
Proposition~\sref{proposition.12.5}{S12.5} gives strong convergence on the core. For strongly convergent $u_n\to u$ use the same approximants $F_j$ as in \sref{definition.12.2}{S12.2}. The cutoff and limiting approximation errors after evolution are bounded by those before evolution, by contractivity. This extends the assertion to all such sequences. The form conclusion follows by \sref{theorem.12.18}{S12.18}.

\sresult{theorem.12.39}{Theorem S12.39 (persistence of the physical threshold).}
Assume \sref{hypothesis.12.37}{S12.37} and \sref{hypothesis.12.38}{S12.38} on the same family. The cutoff forms converge in the generalized Mosco sense to the form of the limiting bounded-observable Hamiltonian. Write $P=|\Omega\rangle\langle\Omega|$. The projections onto the constant lines converge on strongly convergent vectors, and
\begin{equation}
 \ker H=\mathbb C\Omega,\qquad
 \operatorname{spec}(H)\subset\{0\}\cup[m_*,\infty),\qquad
 \|e^{-tH}(I-P)\|\leq e^{-m_*t}\quad(t\geq0).
\end{equation}
The common unit gives $\Omega_n=\Phi_n1\to\Phi1=\Omega$ strongly. If $u_n\to u$, weak testing against the unit gives $\langle\Omega_n,u_n\rangle\to\langle\Omega,u\rangle$. Hence $P_nu_n\to Pu$ and the norms of the orthogonal components converge. At this stage $P$ projects onto a known invariant line.

Fix $0<r<m_*$. For each vector in the centered cutoff core, the spectral theorem bounds $\langle v,e^{-tH_n}v\rangle$ below by $e^{-rt}\|E_{H_n}((0,r])v\|^2$. The bound in \sref{hypothesis.12.38}{S12.38} makes that projection vanish by taking $t\to\infty$. Density removes the dependence on $v$, and exhaustion by such $r$ gives $\mathcal E_n(w)\ge m_*\|(I-P_n)w\|^2$. Now choose a recovery sequence $u_n$ for any $u\in\operatorname{Dom}(\mathcal E)$ using \sref{theorem.12.35}{S12.35}. The recovery inequality has precisely the needed direction:
\begin{equation}
 \mathcal E(u)\geq\limsup_n\mathcal E_n(u_n)
             \geq m_*\|(I-P)u\|^2 .
\end{equation}
The constant is invariant, so equality of its span with $\ker H$ follows. Functional calculus gives the spectral exclusion and the semigroup estimate. The physical identification in \sref{hypothesis.13.29}{S13.29} is needed to assign this result to the local fields.

\sresult{corollary.12.26}{Corollary S12.26 (low-energy projections).}
In any vacuum-compatible Mosco comparison with a common positive form bound $m_*$ relative to the normalized invariant lines, for every $0<r<m_*$ one has
\begin{equation}
 \begin{gathered}
 E_{H_n}([0,r])=P_n,\qquad E_H([0,r])=P,\\
 E_{H_n}([0,r])u_n\longrightarrow E_H([0,r])u
 \quad\text{if }u_n\to u\text{ strongly}.
 \end{gathered}
\end{equation}
The form inequalities identify the spectral projections with the constant lines, and convergence follows by the vacuum-coefficient argument above.

\topic{guide.24}{Compactness and the individual energy levels}
\hypertarget{proof.rev.topic.10.1}{}\sresult{definition.12.29}{Definition S12.29 (asymptotic compactness).}
Require that, along every strictly increasing sequence $n_j\to\infty$, any choice $u_j\in\operatorname{Dom}(\mathcal E_{n_j})$ with

\begin{equation*}
 \sup_j\bigl(\|u_j\|^2+\mathcal E_{n_j}(u_j)\bigr)<\infty
 \tag{\stagdest{equation.12.98}S12.98}\label{proof.folio:equation.12.98}
\end{equation*}
has a subsequence converging strongly to a vector of $\mathcal H$. Compact Mosco convergence adds this condition to generalized Mosco convergence.

\sresult{proposition.12.30}{Proposition S12.30 (collective compactness of the resolvent).}
Under \sref{definition.12.29}{S12.29}, for any $\alpha>0$ and norm-bounded selection $f_j$ along any $n_j$, the vectors $G_{n_j,\alpha}f_j$ have a strongly convergent subsequence. In fact the image norms are bounded by $\|f_j\|/\alpha$, and their energies by $\|f_j\|^2/\alpha$ by the resolvent equation. These are the bounds of \sref{equation.12.98}{(S12.98)}.

\sresult{proposition.12.31}{Proposition S12.31 (energy compactness from the resolvent).}
The converse holds if the assertion about bounded selections in \sref{proposition.12.30}{S12.30} holds for one $\alpha_0>0$ on every increasing sequence of cutoffs. The resolvent identity factors $G_{n,\alpha}$ into $G_{n,\alpha_0}$ times a uniformly bounded multiplier $(x+\alpha_0)/(x+\alpha)$ of $H_n$. Thus the same extraction works for any $\alpha>0$. For a selection of energies bounded by $C$, spectral calculus gives
\begin{equation}
 \|u_j-\alpha G_{n_j,\alpha}u_j\|^2
 =\int_{[0,\infty)}\left(\frac{x}{x+\alpha}\right)^2d\mu_{u_j}^{(n_j)}(x)
 \leq C/\alpha .
\end{equation}
For $\alpha_k\uparrow\infty$ take successive subsequences, then a diagonal on which all fixed-$k$ approximants converge strongly to limits $v_k$. The displayed bound gives $\|v_k-v_l\|\leq\sqrt{C/\alpha_k}+\sqrt{C/\alpha_l}$. Hence $v_k\to v$ for some $v\in\mathcal H$. The cutoff vectors converge strongly to $v$ by the same approximation bound and the definition through common core vectors. The quantifier over subsequences is needed at each extraction.

\sresult{theorem.12.32}{Theorem S12.32 (discrete spectrum under compact convergence).}
Assume compact Mosco convergence and compact resolvent for $H$ and every $H_n$. List the discrete eigenvalues in increasing order and count them with multiplicity. For each fixed index $k$ of the limiting list,

\begin{equation*}
 \lambda_{n,k}\longrightarrow\lambda_k .
 \tag{\stagdest{equation.12.108}S12.108}\label{proof.folio:equation.12.108}
\end{equation*}
For a bounded interval whose endpoints are in the resolvent set of $H$, the corresponding ranks eventually agree.

Fix $\alpha>0$ and apply min-max to the positive compact resolvents, whose decreasing eigenvalues are $r_{n,k}=(\lambda_{n,k}+\alpha)^{-1}$ and $r_k=(\lambda_k+\alpha)^{-1}$. Strong cutoff representatives of the first $k$ orthonormal limiting eigenvectors have Gram matrices converging to the identity. Orthonormalizing and using strong resolvent convergence gives $\liminf_n r_{n,k}\geq r_k$. If $r_{n,k}\ge r_k+\eta$ on a subsequence for some $\eta>0$, the first $k$ orthonormal cutoff resolvent eigenvectors there have bounded Hamiltonian energies. Extract strong limits successively using \sref{definition.12.29}{S12.29}, also taking convergent subsequences of their bounded resolvent eigenvalues. The limits are orthonormal resolvent eigenvectors with eigenvalues at least $r_k+\eta$. This contradicts min-max for $r_k$. The same extraction excludes an excess of orthonormal states above any positive resolvent threshold outside the limiting spectrum, even for a finite-dimensional limiting space. Taking the difference of the ranks at two such thresholds gives the interval assertion. Compactness enters this individual-level statement; the form inequality in \sref{theorem.12.39}{S12.39} used recovery of one limiting vector at a time.

\topic{guide.31}{Physical time on a common algebra}
\sresult{hypothesis.12.37}{Hypothesis S12.37 (the comparison of physical time).}
Use the same stationary cutoff states, spatial limits, continuum subsequence and normalization of time as for the Euclidean observables. Construct a common unital complex algebra $\mathcal D_+$ of bounded gauge-invariant positive-time cylinders with the stated reflection and time translations. Its forms $q_a(F,G)=\omega_a((\Theta_{\rm cyl}F)G)$ and $q(F,G)=\omega((\Theta_{\rm cyl}F)G)$ must be positive semidefinite. The quotient completions are separable, and the quotient images must be dense in the intended cutoff spaces and in the full limiting bounded-observable space. The states define strongly continuous self-adjoint contraction semigroups $S_a(t)=e^{-tH_a}$ and $S(t)=e^{-tH}$ in physical time. For every $F,G\in\mathcal D_+$ and every fixed $t\geq0$, establish
\begin{equation}
 q_a(F,G)\longrightarrow q(F,G),\qquad
 \langle[F]_a,S_a(t)[G]_a\rangle
   \longrightarrow\langle[F],S(t)[G]\rangle .
\end{equation}
The constant cylinder has unit norm and is invariant in each space. These conditions compare the bounded cylinder algebras. Their identification with the reconstructed local fields requires the independent vacuum- and time-preserving unitary onto the physical local-field space in \sref{hypothesis.13.29}{S13.29}.

\sresult{hypothesis.12.38}{Hypothesis S12.38 (uniform decay on the centered cutoff spaces).}
For every cutoff in \sref{hypothesis.12.37}{S12.37}, verify $P_a=E_{H_a}(\{0\})=|\Omega_a\rangle\langle\Omega_a|$ with $\|\Omega_a\|=1$. In $(I-P_a)\mathcal H_a$ choose a norm-dense gauge-invariant subspace $\mathcal D_a$. The dynamical input is a single $m_*>0$, independent of lattice spacing, spatial volume and renormalization depth, such that for each $v\in\mathcal D_a$ there is a finite $C_{a,v}\geq0$ for which
\begin{equation}
 \langle v,e^{-tH_a}v\rangle\leq C_{a,v}e^{-m_*t}
 \qquad(t\geq0).
\end{equation}
The prefactor may depend on the cutoff and on $v$. The decay hypothesis can be supplied by a uniform bound for the Wilson Hamiltonian on this same family, with the stationary-state and insertion identifications of \sref{proposition.11.25}{S11.25}. Conversely, its physical strength is exactly a cutoff gap, by the positivity argument in \sref{theorem.12.39}{S12.39}. It leaves the simplicity of the limiting vacuum to be deduced from recovery.

\topic{proof.detail.continuum.projections}{Spectral projections and compactness for individual levels}
Suppose the cutoff and limiting Hamiltonians $H_n$ and $H$ obey the conclusions of Theorem~\sref{theorem.12.39}{S12.39} in their Hilbert comparison system. Write $\mathcal E_n$ for the quadratic form of $H_n$. Let $P_n=|\Omega_n\rangle\langle\Omega_n|$ denote the vacuum projections in a sequence of cutoff spaces and $P=|\Omega\rangle\langle\Omega|$ the projection in the limiting comparison space. Fix $r$ with $0<r<m_*$. The cutoff inequality excludes positive spectrum of $H_n$ up to $r$. Its limiting counterpart excludes positive spectrum of $H$ in the same interval. Hence
\begin{equation}
 E_{H_n}([0,r])=P_n,\qquad E_H([0,r])=P .
\end{equation}
In particular, if $u_n\to u$ strongly in the comparison system, the low-energy part of $u_n$ converges strongly to that of $u$ (Corollary~\sref{corollary.12.26}{S12.26}). There is no continuity assumption at the eigenvalue zero in this argument. The interval may equivalently be enlarged to $(-\varepsilon,r]$ with $\varepsilon>0$, whose two endpoints are outside the spectrum.

At finite cutoff the estimate rules out any sequence of unit vectors $v_n$ in the form domains, orthogonal to the cutoff vacua, with $\liminf_n\mathcal E_n(v_n)<m_*$. In the limit, suppose a compact set $K\subset(0,m_*)$ carried limiting spectral weight. A unit vector in $\operatorname{Ran} E_H(K)$ would be orthogonal to $\Omega$, would lie in the form domain, and would have energy at most $\max K<m_*$. This contradicts the recovered form inequality. Exhaustion by compact intervals gives the spectral exclusion throughout $(0,m_*)$. The two arguments work even if the positive spectrum is continuous at its lower edge.

A stronger compactness property enters when individual eigenvalues are to be followed along the cutoff family. Definition~\sref{definition.12.29}{S12.29} requires that, for every increasing sequence $n_j\to\infty$, each choice $v_j\in\mathcal H_{n_j}$ with uniformly bounded norms and form energies admit a subsequence strongly convergent in the comparison system. This quantifier permits extraction along the subsequence on which an eigenvalue bound could fail. For example, put $G_{n,\alpha}=(H_n+\alpha I)^{-1}$ with $\alpha>0$. For a form-domain vector $u_n$, spectral calculus gives
\begin{equation}
 \|u_n-\alpha G_{n,\alpha}u_n\|^2
 =\int_{[0,\infty)}\left(\frac{x}{x+\alpha}\right)^2\,d\mu^{(n)}_{u_n}(x)
 \leq \alpha^{-1}\mathcal E_n(u_n),
\end{equation}
where $\mu^{(n)}_{u_n}$ is its spectral measure. Uniform energy control therefore makes the resolvent approximants uniformly close as $\alpha$ increases. If the resolvents are collectively compact along every such index subsequence, a diagonal extraction from these approximants gives a strongly convergent subsequence (Proposition~\sref{proposition.12.31}{S12.31}). Together with generalized Mosco convergence, this compactness controls discrete eigenvalues and their multiplicities under the hypotheses of Theorem~\sref{theorem.12.32}{S12.32}. For the gap estimate it suffices to recover each vector in the limiting form domain.
\endgroup
\Dtopic{full.12}{Variational convergence of the physical Hamiltonians}
The removal of a lattice cutoff does not ordinarily take place inside a single Hilbert space.  At lattice spacing $a$, the physical Hilbert space is obtained by completing a cutoff-dependent Osterwalder-Schrader quotient, the vacuum is represented by a cutoff-dependent cyclic vector, and the Hamiltonian is the generator of a cutoff-dependent physical-time semigroup.  The continuum Hilbert space is reconstructed only after the limiting Schwinger functions have been obtained.  Consequently, an expression such as $H_a\to H$ has no mathematical meaning until one specifies how vectors in the different Hilbert spaces are to be compared.  After the comparison system has been fixed, strong resolvent convergence preserves an open spectral interval excluded uniformly from all approximants.  The application must additionally identify the normalized physical time, the surviving vacuum, the reconstructed generator, and a nontrivial limiting theory.

The appropriate functional-analytic language is the convergence of spectral structures developed from Mosco's variational convergence and extended to varying Hilbert spaces by Kuwae and Shioya \cite{r20,Mosco1994,r21}.  The purpose of this section is to establish, in a form adapted to the Yang-Mills construction, the precise implications that are required later.  A common algebraic core defines weak and strong convergence across the varying spaces.  Generalized Mosco convergence is then shown to be equivalent to strong convergence of resolvents and physical-time semigroups.  Vacuum vectors and the associated rank-one projections are incorporated explicitly.  The main spectral result proves that a cutoff-uniform Poincar\'e inequality passes to the limiting closed form and therefore yields a genuine lower spectral bound on the whole continuum vacuum complement.  Compact spectral convergence is treated separately, because it is relevant to the convergence of individual eigenvalues but is not needed for the transfer of a uniform mass threshold.  The gap-transfer assertion is a vacuum-compatible specialization of variational spectral stability \cite[Proposition~2.5]{r21}.  Indeed, if \(f\in C_c((0,m_*))\), a common cutoff gap gives \(f(H_n)=0\).  Strong functional-calculus convergence in the specified comparison system, as in Lemma~\ref{lem:ch11-bounded-functional-calculus}, then gives \(f(H)=0\).  Taking all such \(f\) excludes limiting spectrum in \((0,m_*)\) without compact convergence.  The recovery argument below also identifies the surviving vacuum complement and transfers its coercivity inequality.

The final part of the section constructs the comparison system canonically from convergent Osterwalder-Schrader forms and physical-time matrix elements.  This construction supplies the exact interface between the continuum Schwinger functions developed in Appendix~\ref{ch:continuum}, the cutoff Hamiltonians, and the reconstruction carried out in Appendix~\ref{ch:reconstruction}.  The abstract results proved here are unconditional.  Their application to four-dimensional Yang-Mills theory is stated conditionally on two model-dependent hypotheses: convergence of the physical-time Osterwalder-Schrader matrix elements and a cutoff-uniform physical coercivity estimate. 
\Dtopic{technical.37}{Comparison of cutoff and continuum vectors}
\begin{definition}[Hilbert comparison system]
\label{def:ch11-comparison-system}
A Hilbert comparison system consists of a complex vector space $\mathscr C$, separable complex Hilbert spaces $\mathcal H_n$ and $\mathcal H$, and linear maps
\begin{equation}
 \Phi_n:\mathscr C\longrightarrow\mathcal H_n,
 \qquad
 \Phi:\mathscr C\longrightarrow\mathcal H,
 \label{eq:ch11-comparison-maps}
\end{equation}
such that $\Phi(\mathscr C)$ is dense in $\mathcal H$ and
\begin{equation}
 \lim_{n\to\infty}
 \langle\Phi_nF,\Phi_nG\rangle_{\mathcal H_n}
 =
 \langle\Phi F,\Phi G\rangle_{\mathcal H}
 \label{eq:ch11-core-inner-product-convergence}
\end{equation}
for every $F,G\in\mathscr C$.
\end{definition}

The maps in Definition~\ref{def:ch11-comparison-system} need not be injective.  If $\Phi F=0$, then \eqref{eq:ch11-core-inner-product-convergence} implies $\|\Phi_nF\|_{\mathcal H_n}\to0$, so the comparison theory is insensitive to representatives modulo the limiting null space.  This feature is essential when the Hilbert spaces arise by completing quotient spaces defined by cutoff-dependent Osterwalder-Schrader seminorms.

\begin{definition}[Weak and strong convergence]
\label{def:ch11-varying-convergence}
Let $u_n\in\mathcal H_n$ and $u\in\mathcal H$.  The sequence $u_n$ converges weakly to $u$, written $u_n\rightharpoonup u$, if
\begin{equation}
 \sup_n\|u_n\|_{\mathcal H_n}<\infty
 \label{eq:ch11-weak-boundedness}
\end{equation}
and
\begin{equation}
 \lim_{n\to\infty}
 \langle u_n,\Phi_nF\rangle_{\mathcal H_n}
 =
 \langle u,\Phi F\rangle_{\mathcal H}
 \label{eq:ch11-weak-core-pairing}
\end{equation}
for every $F\in\mathscr C$.

The sequence $u_n$ converges strongly to $u$, written $u_n\to u$, if there exists a sequence $F_j\in\mathscr C$ such that
\begin{equation}
 \Phi F_j\longrightarrow u
 \quad\text{in }\mathcal H
 \label{eq:ch11-core-approximation-limit}
\end{equation}
and
\begin{equation}
 \lim_{j\to\infty}\limsup_{n\to\infty}
 \|u_n-\Phi_nF_j\|_{\mathcal H_n}=0.
 \label{eq:ch11-strong-varying-definition}
\end{equation}
\end{definition}

Definition~\ref{def:ch11-varying-convergence} is the intrinsic strong topology associated with the common core.  It is independent of the chosen approximating sequence $F_j$, because the comparison identity \eqref{eq:ch11-core-inner-product-convergence} transports the limiting core norm to the cutoff spaces.

\begin{lemma}[Lower semicontinuity of the norm]
\label{lem:ch11-weak-norm-lsc}
If $u_n\rightharpoonup u$, then
\begin{equation}
 \|u\|_{\mathcal H}
 \le
 \liminf_{n\to\infty}\|u_n\|_{\mathcal H_n}.
 \label{eq:ch11-weak-norm-lsc}
\end{equation}
\end{lemma}

\begin{proof}
Let $L=\liminf_n\|u_n\|_{\mathcal H_n}$.  Passing to a subsequence realizing the lower limit, and using \eqref{eq:ch11-weak-core-pairing}, the Cauchy-Schwarz inequality, and \eqref{eq:ch11-core-inner-product-convergence}, one obtains for every $F\in\mathscr C$
\begin{align}
 |\langle u,\Phi F\rangle_{\mathcal H}|
 &=
 \lim_{n\to\infty}
 |\langle u_n,\Phi_nF\rangle_{\mathcal H_n}|
 \notag\\
 &\le
 L\,\|\Phi F\|_{\mathcal H}.
 \label{eq:ch11-core-duality-bound}
\end{align}
The density of $\Phi(\mathscr C)$ in $\mathcal H$ and the Hilbert-space dual characterization of the norm imply $\|u\|_{\mathcal H}\le L$.
\end{proof}

\begin{lemma}[Weak subsequential compactness]
\label{lem:ch11-weak-subsequence}
Every sequence $u_n\in\mathcal H_n$ satisfying $\sup_n\|u_n\|_{\mathcal H_n}<\infty$ has a weakly convergent subsequence in the sense of Definition~\ref{def:ch11-varying-convergence}.
\end{lemma}

\begin{proof}
Since $\mathcal H$ is separable and $\Phi(\mathscr C)$ is dense, there exist $F_1,F_2,\ldots\in\mathscr C$ whose images have dense complex linear span in $\mathcal H$.  A diagonal extraction gives a subsequence, again denoted by $u_n$, for which
\begin{equation}
 \lim_{n\to\infty}
 \langle u_n,\Phi_nF_k\rangle_{\mathcal H_n}
 \label{eq:ch11-diagonal-pairing-limit}
\end{equation}
exists for every $k$.

Let $\mathscr D$ be the algebraic span of the vectors $\Phi F_k$.  For
$w=\sum_{k=1}^m c_k\Phi F_k$, define
\begin{equation}
 L(w)=
 \lim_{n\to\infty}
 \left\langle
 u_n,\sum_{k=1}^m c_k\Phi_nF_k
 \right\rangle_{\mathcal H_n}.
 \label{eq:ch11-limit-functional}
\end{equation}
This definition is independent of the chosen representation of $w$.  Indeed, if $w=0$, then \eqref{eq:ch11-core-inner-product-convergence} gives
\begin{equation}
 \left\|\sum_{k=1}^m c_k\Phi_nF_k\right\|_{\mathcal H_n}
 \longrightarrow0,
 \label{eq:ch11-relation-preservation}
\end{equation}
and the uniform bound on $\|u_n\|$ forces the right-hand side of \eqref{eq:ch11-limit-functional} to vanish.  If $M=\sup_n\|u_n\|$, then
\begin{equation}
 |L(w)|\le M\|w\|_{\mathcal H}
 \qquad(w\in\mathscr D).
 \label{eq:ch11-functional-bound}
\end{equation}
Hence $L$ extends uniquely to a bounded conjugate-linear functional on $\mathcal H$.  The Riesz representation theorem provides $u\in\mathcal H$ such that
\begin{equation}
 L(w)=\langle u,w\rangle_{\mathcal H}
 \qquad(w\in\mathcal H).
 \label{eq:ch11-riesz-limit-vector}
\end{equation}

To verify convergence against an arbitrary $F\in\mathscr C$, choose
$w=\sum_{k=1}^m c_k\Phi F_k$ with $\|\Phi F-w\|_{\mathcal H}<\varepsilon$ and set $w_n=\sum_{k=1}^m c_k\Phi_nF_k$.  Then
\begin{equation}
 \|\Phi_nF-w_n\|_{\mathcal H_n}
 \longrightarrow
 \|\Phi F-w\|_{\mathcal H}
 \label{eq:ch11-core-approximation-transfer}
\end{equation}
by \eqref{eq:ch11-core-inner-product-convergence}.  Therefore
\begin{align}
 &\limsup_{n\to\infty}
 \left|
 \langle u_n,\Phi_nF\rangle_{\mathcal H_n}
 -
 \langle u,\Phi F\rangle_{\mathcal H}
 \right|
 \notag\\
 &\qquad\le
 M\|\Phi F-w\|_{\mathcal H}
 +
 \|u\|_{\mathcal H}\|\Phi F-w\|_{\mathcal H}
 \le(M+\|u\|)\varepsilon.
 \label{eq:ch11-extend-pairing-convergence}
\end{align}
Letting $\varepsilon\downarrow0$ proves weak convergence.
\end{proof}

\begin{proposition}[Characterization of strong convergence]
\label{prop:ch11-strong-characterization}
A sequence $u_n\in\mathcal H_n$ converges strongly to $u\in\mathcal H$ if and only if it converges weakly to $u$ and
\begin{equation}
 \lim_{n\to\infty}\|u_n\|_{\mathcal H_n}=\|u\|_{\mathcal H}.
 \label{eq:ch11-norm-characterization}
\end{equation}
\end{proposition}

\begin{proof}
Assume first that $u_n\to u$ strongly and choose $F_j$ as in Definition~\ref{def:ch11-varying-convergence}.  The triangle inequality and \eqref{eq:ch11-core-inner-product-convergence} yield
\begin{equation}
 \limsup_{n\to\infty}
 \left|
 \|u_n\|_{\mathcal H_n}-\|\Phi F_j\|_{\mathcal H}
 \right|
 \le
 \limsup_{n\to\infty}
 \|u_n-\Phi_nF_j\|_{\mathcal H_n}.
 \label{eq:ch11-strong-norm-control}
\end{equation}
Taking $j\to\infty$ proves \eqref{eq:ch11-norm-characterization}.  For $G\in\mathscr C$,
\begin{align}
 &\left|
 \langle u_n,\Phi_nG\rangle_{\mathcal H_n}
 -
 \langle u,\Phi G\rangle_{\mathcal H}
 \right|
 \notag\\
 &\quad\le
 \|u_n-\Phi_nF_j\|_{\mathcal H_n}\|\Phi_nG\|_{\mathcal H_n}
 +
 \left|
 \langle\Phi_nF_j,\Phi_nG\rangle_{\mathcal H_n}
 -
 \langle\Phi F_j,\Phi G\rangle_{\mathcal H}
 \right|
 \notag\\
 &\qquad+
 \|u-\Phi F_j\|_{\mathcal H}\|\Phi G\|_{\mathcal H}.
 \label{eq:ch11-strong-implies-weak-estimate}
\end{align}
Taking first $n\to\infty$ and then $j\to\infty$ proves weak convergence.

Conversely, suppose $u_n\rightharpoonup u$ and \eqref{eq:ch11-norm-characterization} holds.  Choose $F_j\in\mathscr C$ with $\Phi F_j\to u$.  For fixed $j$,
\begin{align}
 \|u_n-\Phi_nF_j\|_{\mathcal H_n}^2
 &=
 \|u_n\|_{\mathcal H_n}^2
 +
 \|\Phi_nF_j\|_{\mathcal H_n}^2
 -
 2\operatorname{Re}\langle u_n,\Phi_nF_j\rangle_{\mathcal H_n}.
 \label{eq:ch11-distance-polarization}
\end{align}
The right-hand side converges to $\|u-\Phi F_j\|_{\mathcal H}^2$.  Hence
\begin{equation}
 \lim_{j\to\infty}\limsup_{n\to\infty}
 \|u_n-\Phi_nF_j\|_{\mathcal H_n}=0,
 \label{eq:ch11-weak-plus-norm-strong}
\end{equation}
which is the strong-convergence condition.
\end{proof}

\begin{lemma}[Convergence of mixed inner products]
\label{lem:ch11-mixed-inner-products}
If $u_n\to u$ strongly and $v_n\rightharpoonup v$ weakly, then
\begin{equation}
 \langle v_n,u_n\rangle_{\mathcal H_n}
 \longrightarrow
 \langle v,u\rangle_{\mathcal H}.
 \label{eq:ch11-mixed-inner-product-limit}
\end{equation}
In particular, the conclusion holds if both sequences converge strongly.
\end{lemma}

\begin{proof}
Choose $F_j$ as in Definition~\ref{def:ch11-varying-convergence} for the strong sequence $u_n$.  Since weakly convergent sequences are norm bounded,
\begin{align}
 &\left|
 \langle v_n,u_n\rangle_{\mathcal H_n}
 -
 \langle v,u\rangle_{\mathcal H}
 \right|
 \notag\\
 &\quad\le
 \|v_n\|_{\mathcal H_n}\|u_n-\Phi_nF_j\|_{\mathcal H_n}
 +
 \left|
 \langle v_n,\Phi_nF_j\rangle_{\mathcal H_n}
 -
 \langle v,\Phi F_j\rangle_{\mathcal H}
 \right|
 +
 \|v\|_{\mathcal H}\|\Phi F_j-u\|_{\mathcal H}.
 \label{eq:ch11-mixed-pairing-estimate}
\end{align}
First let $n\to\infty$ and then $j\to\infty$.
\end{proof}

\begin{lemma}[Diagonal selection]
\label{lem:ch11-diagonal-strong}
Suppose $u^{(k)}\to u$ in $\mathcal H$ and, for every fixed $k$, the sequence $u_n^{(k)}\in\mathcal H_n$ converges strongly to $u^{(k)}$.  Then there is an increasing function $k(n)\to\infty$ for which
\begin{equation}
 u_n^{(k(n))}\longrightarrow u
 \quad\text{strongly}.
 \label{eq:ch11-diagonal-strong-convergence}
\end{equation}
If nonnegative numbers $A_n^{(k)}$ and $A^{(k)}$ satisfy
\begin{equation}
 \limsup_{n\to\infty}A_n^{(k)}\le A^{(k)},
 \qquad
 \limsup_{k\to\infty}A^{(k)}\le A,
 \label{eq:ch11-diagonal-assumptions}
\end{equation}
then the diagonal may be chosen so that
\begin{equation}
 \limsup_{n\to\infty}A_n^{(k(n))}\le A.
 \label{eq:ch11-diagonal-energy}
\end{equation}
\end{lemma}

\begin{proof}
Set $\varepsilon_k=2^{-k}+\|u^{(k)}-u\|_{\mathcal H}$.  By strong convergence of $u_n^{(k)}$ to $u^{(k)}$, choose $F_k\in\mathscr C$ so that
\begin{equation}
 \|\Phi F_k-u^{(k)}\|_{\mathcal H}<\varepsilon_k,
 \qquad
 \limsup_{n\to\infty}
 \|u_n^{(k)}-\Phi_nF_k\|_{\mathcal H_n}<\varepsilon_k.
 \label{eq:ch11-diagonal-core-choice}
\end{equation}
There is a strictly increasing sequence $N_k$ such that, for $n\ge N_k$,
\begin{equation}
 \|u_n^{(k)}-\Phi_nF_k\|_{\mathcal H_n}<2\varepsilon_k.
 \label{eq:ch11-diagonal-nk-choice}
\end{equation} \begingroup{} Enlarge $N_k$ further so that \begin{equation} \left| \|\Phi_n(F_k-F_j)\|_{\mathcal H_n} -\|\Phi(F_k-F_j)\|_{\mathcal H} \right|<2^{-k} \qquad(1\le j\le k,\ n\ge N_k). \end{equation} These finitely many requirements follow from the comparison condition for fixed core vectors. \endgroup{}
If the quantities in \eqref{eq:ch11-diagonal-assumptions} are present, enlarge $N_k$ so that $A_n^{(k)}\le A^{(k)}+2^{-k}$ for $n\ge N_k$.  Define $k(n)=k$ when $N_k\le n<N_{k+1}$. Set $k(n)=1$ for $n<N_1$.  Then $\Phi F_{k(n)}\to u$ and
\begin{equation}
 \|u_n^{(k(n))}-\Phi_nF_{k(n)}\|_{\mathcal H_n}
 <2\varepsilon_{k(n)}\longrightarrow0.
 \label{eq:ch11-diagonal-final-bound}
\end{equation}
\begingroup{} For each fixed $j$, eventually $k(n)\ge j$, and \begin{equation} \|u_n^{(k(n))}-\Phi_nF_j\|_{\mathcal H_n} \le 2\varepsilon_{k(n)}+2^{-k(n)} +\|\Phi F_{k(n)}-\Phi F_j\|_{\mathcal H}. \end{equation} Consequently, \begin{equation} \limsup_n \|u_n^{(k(n))}-\Phi_nF_j\|_{\mathcal H_n} \le \|u-\Phi F_j\|_{\mathcal H} \longrightarrow0 \qquad(j\to\infty). \end{equation} This proves strong convergence. \endgroup{}  The energy conclusion follows from the enlarged choice of $N_k$ and \eqref{eq:ch11-diagonal-assumptions}.
\end{proof}

\begin{lemma}[Existence of strongly convergent representatives]
\label{lem:ch11-existence-strong-representatives}
For every $u\in\mathcal H$ there exists $u_n\in\mathcal H_n$ such that $u_n\to u$ strongly.
\end{lemma}

\begin{proof}
Choose $F_k\in\mathscr C$ with $\Phi F_k\to u$.  For fixed $k$, the constant sequence of core representatives $\Phi_nF_k$ converges strongly to $\Phi F_k$.  Lemma~\ref{lem:ch11-diagonal-strong} supplies a diagonal sequence converging strongly to $u$.
\end{proof} 
Let $\mathcal E_n$ be densely defined, closed, nonnegative sesquilinear forms on $\mathcal H_n$, and let $\mathcal E$ be such a form on $\mathcal H$.  We write $\mathcal E_n(u)=\mathcal E_n(u,u)$ and extend each quadratic form to the whole Hilbert space by setting it equal to $+\infty$ outside its form domain.  By the first representation theorem there exist unique nonnegative self-adjoint operators $H_n$ and $H$ such that
\begin{equation}
 \operatorname{Dom}(\mathcal E_n)=\operatorname{Dom}(H_n^{1/2}),
 \qquad
 \mathcal E_n(u,v)=
 \langle H_n^{1/2}u,H_n^{1/2}v\rangle_{\mathcal H_n},
 \label{eq:ch11-form-representation-cutoff}
\end{equation}
and analogously for $\mathcal E$ and $H$; see \cite[Chap.~VI, Sec.~2]{Kato1995}.

\Dtopic{technical.38}{Mosco convergence, resolvents and semigroups}
\begin{definition}[Generalized Mosco convergence]
\label{def:ch11-mosco}
The forms $\mathcal E_n$ converge to $\mathcal E$ in the generalized Mosco sense if the following two conditions hold.  Whenever $u_n\rightharpoonup u$ weakly,
\begin{equation}
 \mathcal E(u)
 \le
 \liminf_{n\to\infty}\mathcal E_n(u_n).
 \label{eq:ch11-mosco-liminf}
\end{equation}
For every $u\in\mathcal H$, there exists $u_n\to u$ strongly such that
\begin{equation}
 \limsup_{n\to\infty}\mathcal E_n(u_n)
 \le
 \mathcal E(u).
 \label{eq:ch11-mosco-recovery}
\end{equation}
Such a sequence is called a recovery sequence for $u$.
\end{definition}

\begin{lemma}[Uniqueness of the Mosco limit]
\label{lem:ch11-mosco-uniqueness}
A sequence of closed nonnegative forms has at most one generalized Mosco limit on a fixed Hilbert comparison system.
\end{lemma}

\begin{proof}
Suppose both $\mathcal E$ and $\mathcal F$ are generalized Mosco limits of $\mathcal E_n$.  Let $u\in\mathcal H$ with $\mathcal E(u)<\infty$, and let $u_n\to u$ be an $\mathcal E$-recovery sequence.  The liminf property for $\mathcal F$ gives
\begin{equation}
 \mathcal F(u)
 \le
 \liminf_n\mathcal E_n(u_n)
 \le
 \limsup_n\mathcal E_n(u_n)
 \le
 \mathcal E(u).
 \label{eq:ch11-mosco-uniqueness-one}
\end{equation}
Interchanging $\mathcal E$ and $\mathcal F$ gives the reverse inequality whenever $\mathcal F(u)<\infty$.  If one value is infinite, the finite-direction inequality forces the other to be infinite as well.  Hence $\mathcal E=\mathcal F$ as extended quadratic forms.
\end{proof}

For $\alpha>0$, define
\begin{equation}
 G_{n,\alpha}=(H_n+\alpha)^{-1},
 \qquad
 G_\alpha=(H+\alpha)^{-1}.
 \label{eq:ch11-resolvents}
\end{equation}

\begin{lemma}[Variational characterization of the resolvent]
\label{lem:ch11-resolvent-variational}
For $f\in\mathcal H$ and $\alpha>0$, the vector $u=G_\alpha f$ is the unique minimizer of
\begin{equation}
 \mathscr F_{\alpha,f}(v)
 =
 \mathcal E(v)+\alpha\|v\|_{\mathcal H}^2
 -2\operatorname{Re}\langle f,v\rangle_{\mathcal H}.
 \label{eq:ch11-resolvent-functional}
\end{equation}
It satisfies
\begin{equation}
 \mathcal E(u,v)+\alpha\langle u,v\rangle_{\mathcal H}
 =
 \langle f,v\rangle_{\mathcal H}
 \qquad(v\in\operatorname{Dom}(\mathcal E)),
 \label{eq:ch11-resolvent-weak-equation}
\end{equation}
and
\begin{equation}
 \|u\|_{\mathcal H}\le\alpha^{-1}\|f\|_{\mathcal H},
 \qquad
 \mathcal E(u)+\alpha\|u\|_{\mathcal H}^2
 =
 \operatorname{Re}\langle f,u\rangle_{\mathcal H}.
 \label{eq:ch11-resolvent-energy-identity}
\end{equation}
The same statements hold for $G_{n,\alpha}$ on $\mathcal H_n$.
\end{lemma}

\begin{proof}
The expression
\begin{equation}
 (v,w)_\alpha=\mathcal E(v,w)+\alpha\langle v,w\rangle_{\mathcal H}
 \label{eq:ch11-alpha-form-inner-product}
\end{equation}
defines a complete inner product on $\operatorname{Dom}(\mathcal E)$ because $\mathcal E$ is closed.  Since $\|v\|\le\alpha^{-1/2}\|v\|_\alpha$, the functional $v\mapsto\langle f,v\rangle$ is continuous in the form norm.  The Riesz theorem gives a unique $u$ satisfying \eqref{eq:ch11-resolvent-weak-equation}; the first representation theorem identifies it with $(H+\alpha)^{-1}f$.  For $w\in\operatorname{Dom}(\mathcal E)$, expansion and \eqref{eq:ch11-resolvent-weak-equation} give
\begin{equation}
 \mathscr F_{\alpha,f}(u+w)
 =
 \mathscr F_{\alpha,f}(u)
 +
 \mathcal E(w)+\alpha\|w\|^2,
 \label{eq:ch11-resolvent-completion-square}
\end{equation}
which proves uniqueness of the minimizer.  Taking $v=u$ gives the energy identity.  The norm estimate follows from
$\alpha\|u\|^2\le\|f\|\|u\|$.
\end{proof}

\begin{theorem}[Mosco convergence implies strong resolvent convergence]
\label{thm:ch11-mosco-to-resolvent}
Assume $\mathcal E_n$ converges to $\mathcal E$ in the generalized Mosco sense.  If $f_n\to f$ strongly, then for every $\alpha>0$,
\begin{equation}
 G_{n,\alpha}f_n
 \longrightarrow
 G_\alpha f
 \quad\text{strongly}.
 \label{eq:ch11-strong-resolvent-convergence}
\end{equation}
\end{theorem}

\begin{proof}
Set $u_n=G_{n,\alpha}f_n$.  Strong convergence of $f_n$ implies boundedness of $\|f_n\|$, and Lemma~\ref{lem:ch11-resolvent-variational} gives
\begin{equation}
 \sup_n\bigl(\|u_n\|_{\mathcal H_n}^2+\mathcal E_n(u_n)\bigr)<\infty.
 \label{eq:ch11-resolvent-uniform-bound}
\end{equation}
Every subsequence therefore has a further subsequence, again denoted by $u_n$, that converges weakly to some $u\in\mathcal H$.

Let $v\in\mathcal H$ and choose a Mosco recovery sequence $v_n\to v$.  Since $u_n$ minimizes the cutoff functional,
\begin{equation}
 \mathscr F^{(n)}_{\alpha,f_n}(u_n)
 \le
 \mathscr F^{(n)}_{\alpha,f_n}(v_n).
 \label{eq:ch11-minimizer-inequality}
\end{equation}
The liminf property, Lemma~\ref{lem:ch11-weak-norm-lsc}, and Lemma~\ref{lem:ch11-mixed-inner-products} imply
\begin{equation}
 \mathscr F_{\alpha,f}(u)
 \le
 \liminf_{n\to\infty}
 \mathscr F^{(n)}_{\alpha,f_n}(u_n).
 \label{eq:ch11-resolvent-functional-liminf}
\end{equation}
The recovery property, norm convergence, and mixed-inner-product convergence give
\begin{equation}
 \limsup_{n\to\infty}
 \mathscr F^{(n)}_{\alpha,f_n}(v_n)
 \le
 \mathscr F_{\alpha,f}(v).
 \label{eq:ch11-resolvent-functional-limsup}
\end{equation}
Combining these inequalities shows that $u$ minimizes $\mathscr F_{\alpha,f}$.  By Lemma~\ref{lem:ch11-resolvent-variational}, $u=G_\alpha f$.  Since every weakly convergent subsequence has the same limit, the whole sequence converges weakly to $G_\alpha f$.

The cutoff energy identity yields
\begin{equation}
 \mathcal E_n(u_n)+\alpha\|u_n\|^2
 =
 \operatorname{Re}\langle f_n,u_n\rangle
 \longrightarrow
 \operatorname{Re}\langle f,u\rangle
 =
 \mathcal E(u)+\alpha\|u\|^2.
 \label{eq:ch11-resolvent-total-energy-convergence}
\end{equation}
The Mosco liminf inequality gives $\mathcal E(u)\le\liminf_n\mathcal E_n(u_n)$.  Consequently,
\begin{equation}
 \limsup_n\|u_n\|^2
 \le
 \alpha^{-1}
 \left(
 \mathcal E(u)+\alpha\|u\|^2-\liminf_n\mathcal E_n(u_n)
 \right)
 \le
 \|u\|^2.
 \label{eq:ch11-resolvent-norm-limsup}
\end{equation}
Together with Lemma~\ref{lem:ch11-weak-norm-lsc}, this proves convergence of the norms.  Proposition~\ref{prop:ch11-strong-characterization} now gives strong convergence.
\end{proof}

\begin{definition}[Strong resolvent convergence on varying spaces]
\label{def:ch11-strong-resolvent}
The operators $H_n$ converge to $H$ in the strong resolvent sense relative to the comparison system if, for one and hence every $\alpha>0$, $f_n\to f$ strongly implies
\begin{equation}
 (H_n+\alpha)^{-1}f_n
 \longrightarrow
 (H+\alpha)^{-1}f
 \quad\text{strongly}.
 \label{eq:ch11-varying-strong-resolvent-definition}
\end{equation}
\end{definition}

\begin{lemma}[Bounded functional calculus]
\label{lem:ch11-bounded-functional-calculus}
Assume strong resolvent convergence.  Let $b:[0,\infty]\to\mathbb C$ be continuous on the one-point compactification.  If $f_n\to f$ strongly, then
\begin{equation}
 b(H_n)f_n\longrightarrow b(H)f
 \quad\text{strongly}.
 \label{eq:ch11-bounded-functional-calculus}
\end{equation}
\end{lemma}

\begin{proof}
Fix $\alpha>0$ and put $R_n=(H_n+\alpha)^{-1}$ and $R=(H+\alpha)^{-1}$.  The spectra of these operators lie in $[0,\alpha^{-1}]$, and strong resolvent convergence is precisely strong convergence of $R_n$ on strongly convergent vectors.  If $p$ is a polynomial, repeated use of strong convergence and uniform boundedness of $R_n$ gives
\begin{equation}
 p(R_n)f_n\longrightarrow p(R)f
 \quad\text{strongly}.
 \label{eq:ch11-polynomial-functional-convergence}
\end{equation}
Define $g:[0,\alpha^{-1}]\to\mathbb C$ by
\begin{equation}
 g(s)=b(s^{-1}-\alpha)\quad(s>0),
 \qquad
 g(0)=b(\infty).
 \label{eq:ch11-functional-transform}
\end{equation}
Continuity of $b$ at infinity makes $g$ continuous at zero.  By the Weierstrass theorem, polynomials approximate $g$ uniformly on $[0,\alpha^{-1}]$.  The spectral theorem then gives uniform operator-norm approximation of $g(R_n)$ and $g(R)$ by the corresponding polynomials.  Since $g(R_n)=b(H_n)$ and $g(R)=b(H)$, \eqref{eq:ch11-bounded-functional-calculus} follows.
\end{proof}

\begin{theorem}[Strong resolvent convergence implies Mosco convergence]
\label{thm:ch11-resolvent-to-mosco}
Assume $H_n$ converges to $H$ in the strong resolvent sense relative to the comparison system.  Then the associated forms $\mathcal E_n$ converge to $\mathcal E$ in the generalized Mosco sense.
\end{theorem}

\begin{proof}
We first prove the liminf condition.  Let $u_n\rightharpoonup u$, and suppose
$L=\liminf_n\mathcal E_n(u_n)<\infty$; otherwise there is nothing to prove.  Passing to a subsequence, assume $\mathcal E_n(u_n)\to L$.  Weak convergence gives $M=\sup_n\|u_n\|<\infty$.

For $\alpha>0$, define
\begin{equation}
 \mathcal E_\alpha(v)=\mathcal E(v)+\alpha\|v\|^2,
 \qquad
 \mathcal E_{n,\alpha}(v)=\mathcal E_n(v)+\alpha\|v\|^2.
 \label{eq:ch11-shifted-forms}
\end{equation}
The shifted form has the dual representation
\begin{equation}
 \mathcal E_\alpha(v)
 =
 \sup_{f\in\mathcal H}
 \left
 \{
 2\operatorname{Re}\langle f,v\rangle
 -
 \langle f,G_\alpha f\rangle
 \right\},
 \label{eq:ch11-form-dual-representation}
\end{equation}
with the convention $+\infty$ outside $\operatorname{Dom}(\mathcal E)$.  To verify the formula, write $A=H+\alpha$.  For $v\in\operatorname{Dom}(A^{1/2})$,
\begin{align}
 2\operatorname{Re}\langle f,v\rangle-\langle f,A^{-1}f\rangle
 &=
 \|A^{1/2}v\|^2
 -
 \|A^{-1/2}f-A^{1/2}v\|^2,
 \label{eq:ch11-form-dual-completion}
\end{align}
and the supremum is approached by spectral truncations of $Av$.  If $v$ is outside the form domain, spectral truncation shows that the supremum is infinite.  The same representation holds for $\mathcal E_{n,\alpha}$.

Fix $f\in\mathcal H$ and choose $f_n\to f$ strongly by Lemma~\ref{lem:ch11-existence-strong-representatives}.  The cutoff dual inequality gives
\begin{equation}
 \mathcal E_{n,\alpha}(u_n)
 \ge
 2\operatorname{Re}\langle f_n,u_n\rangle
 -
 \langle f_n,G_{n,\alpha}f_n\rangle.
 \label{eq:ch11-cutoff-dual-inequality}
\end{equation}
Weak convergence of $u_n$, strong resolvent convergence, and Lemma~\ref{lem:ch11-mixed-inner-products} imply
\begin{equation}
 \liminf_n\mathcal E_{n,\alpha}(u_n)
 \ge
 2\operatorname{Re}\langle f,u\rangle
 -
 \langle f,G_\alpha f\rangle.
 \label{eq:ch11-dual-liminf-fixed-f}
\end{equation}
Taking the supremum over $f$ and using \eqref{eq:ch11-form-dual-representation},
\begin{equation}
 \mathcal E(u)+\alpha\|u\|^2
 \le
 \liminf_n\bigl(\mathcal E_n(u_n)+\alpha\|u_n\|^2\bigr)
 \le
 L+\alpha M^2.
 \label{eq:ch11-shifted-liminf-bound}
\end{equation}
Letting $\alpha\downarrow0$ proves $\mathcal E(u)\le L$.

We now construct recovery sequences.  Let $u\in\operatorname{Dom}(\mathcal E)$ and choose $z_n\to u$ strongly.  For $\alpha>0$ define
\begin{equation}
 u^{(\alpha)}=\alpha G_\alpha u,
 \qquad
 u_n^{(\alpha)}=\alpha G_{n,\alpha}z_n.
 \label{eq:ch11-yosida-recovery}
\end{equation}
Strong resolvent convergence gives $u_n^{(\alpha)}\to u^{(\alpha)}$ for each fixed $\alpha$.  The resolvent identity in Lemma~\ref{lem:ch11-resolvent-variational} yields
\begin{equation}
 \mathcal E_n(u_n^{(\alpha)})
 =
 \alpha\operatorname{Re}\langle z_n,u_n^{(\alpha)}\rangle
 -
 \alpha\|u_n^{(\alpha)}\|^2,
 \label{eq:ch11-yosida-energy-cutoff}
\end{equation}
and hence
\begin{equation}
 \mathcal E_n(u_n^{(\alpha)})
 \longrightarrow
 \mathcal E(u^{(\alpha)}).
 \label{eq:ch11-yosida-energy-convergence}
\end{equation}
By the spectral theorem,
\begin{equation}
 \|u^{(\alpha)}-u\|^2
 =
 \int_{[0,\infty)}
 \left(\frac{x}{x+\alpha}\right)^2
 \,\mathrm d\mu_u(x)
 \longrightarrow0
 \label{eq:ch11-yosida-vector-limit}
\end{equation}
as $\alpha\to\infty$, and
\begin{equation}
 \mathcal E(u^{(\alpha)})
 =
 \int_{[0,\infty)}
 x\left(\frac{\alpha}{x+\alpha}\right)^2
 \,\mathrm d\mu_u(x)
 \longrightarrow
 \mathcal E(u)
 \label{eq:ch11-yosida-energy-limit}
\end{equation}
by dominated convergence.  Choose $\alpha_k\to\infty$ and apply Lemma~\ref{lem:ch11-diagonal-strong} to $u_n^{(\alpha_k)}$, with
$A_n^{(k)}=\mathcal E_n(u_n^{(\alpha_k)})$ and
$A^{(k)}=\mathcal E(u^{(\alpha_k)})$.  The resulting diagonal is a recovery sequence for $u$.  If $\mathcal E(u)=\infty$, any strongly convergent representative is a recovery sequence because \eqref{eq:ch11-mosco-recovery} is then automatic.
\end{proof}

\begin{corollary}[Equivalence of Mosco and resolvent convergence]
\label{cor:ch11-mosco-resolvent-equivalence}
Generalized Mosco convergence of $\mathcal E_n$ to $\mathcal E$ is equivalent to strong resolvent convergence of $H_n$ to $H$ relative to the Hilbert comparison system.
\end{corollary}

\begin{proof}
The forward implication is Theorem~\ref{thm:ch11-mosco-to-resolvent}; the converse is Theorem~\ref{thm:ch11-resolvent-to-mosco}.
\end{proof} 
Write
\begin{equation}
 S_n(t)=e^{-tH_n},
 \qquad
 S(t)=e^{-tH}
 \qquad(t\ge0).
 \label{eq:ch11-semigroups}
\end{equation}

\begin{lemma}[Uniform Euler approximation]
\label{lem:ch11-euler-approximation}
For every $t>0$,
\begin{equation}
 \sup_{x\ge0}
 \left|
 e^{-tx}-\left(1+\frac{tx}{m}\right)^{-m}
 \right|
 \longrightarrow0
 \qquad(m\to\infty).
 \label{eq:ch11-uniform-euler}
\end{equation}
\end{lemma}

\begin{proof}
Set $y=tx$.  On every compact interval $[0,M]$, the functions
$m\log(1+y/m)$ converge uniformly to $y$, and therefore $(1+y/m)^{-m}$ converges uniformly to $e^{-y}$.  If $y\ge M$ and $m\ge M$, then
\begin{equation}
 m\log(1+y/m)
 \ge
 m\log(1+M/m)
 \ge
 \frac{mM}{m+M}
 \ge
 \frac{M}{2},
 \label{eq:ch11-euler-tail-log}
\end{equation}
where $\log(1+s)\ge s/(1+s)$ was used.  Hence
\begin{equation}
 e^{-y}+(1+y/m)^{-m}
 \le
 e^{-M}+e^{-M/2}.
 \label{eq:ch11-euler-tail}
\end{equation}
Choose $M$ so that the right-hand side is arbitrarily small, and then choose $m$ so that convergence on $[0,M]$ is uniform.
\end{proof}

\begin{theorem}[Mosco convergence and semigroup convergence]
\label{thm:ch11-mosco-semigroup-equivalence}
The following three assertions are equivalent: the forms $\mathcal E_n$ converge to $\mathcal E$ in the generalized Mosco sense; the operators $H_n$ converge to $H$ in the strong resolvent sense; for every $t>0$ and every strongly convergent sequence $f_n\to f$,
\begin{equation}
 S_n(t)f_n\longrightarrow S(t)f
 \quad\text{strongly}.
 \label{eq:ch11-semigroup-strong-convergence}
\end{equation}
\end{theorem}

\begin{proof}
This is the varying-Hilbert-space equivalence of
\cite[Theorem~2.4]{r21} for densely defined nonnegative closed forms;
\cite[Theorem~2.4.1 and Corollary~2.6.1]{Mosco1994} treats the fixed-space antecedent.  The comparison
maps and core scalar-product convergence in
Definition~\ref{def:ch11-comparison-system} give the strong and weak
convergence used in that theorem.  In the present notation,
Corollary~\ref{cor:ch11-mosco-resolvent-equivalence} gives the
form-resolvent equivalence, and
Lemma~\ref{lem:ch11-bounded-functional-calculus}, applied to
\(b(x)=e^{-tx}\) for \(t>0\), gives
\eqref{eq:ch11-semigroup-strong-convergence}.  Conversely, the
Laplace representation of \((H_n+\alpha)^{-1}\), contractivity,
and dominated convergence give convergence of its pairings and
norms for every \(\alpha>0\).  Proposition~\ref{prop:ch11-strong-characterization}
then gives the required strong resolvent convergence.
\end{proof}

\begin{corollary}[Continuous functional calculus]
\label{cor:ch11-continuous-functional-calculus}
Assume generalized Mosco convergence.  If $b:[0,\infty]\to\mathbb C$ is continuous and $f_n\to f$ strongly, then
\begin{equation}
 b(H_n)f_n\longrightarrow b(H)f
 \quad\text{strongly}.
 \label{eq:ch11-continuous-functional-convergence}
\end{equation}
In particular, this holds for every $b\in C_0([0,\infty))$ and for every bounded continuous function having a finite limit at infinity.
\end{corollary}

\begin{proof}
Apply Lemma~\ref{lem:ch11-bounded-functional-calculus} and Corollary~\ref{cor:ch11-mosco-resolvent-equivalence}.
\end{proof}

\begin{theorem}[Convergence of spectral projections]
\label{thm:ch11-spectral-projection-convergence}
Assume generalized Mosco convergence.  Let $I\subset[0,\infty)$ be a bounded interval satisfying
\begin{equation}
 E_H(\partial I)=0,
 \label{eq:ch11-boundary-no-spectrum}
\end{equation}
where $E_H$ is the spectral resolution of $H$.  If $u_n\to u$ strongly, then
\begin{equation}
 E_{H_n}(I)u_n\longrightarrow E_H(I)u
 \quad\text{strongly}.
 \label{eq:ch11-spectral-projection-strong}
\end{equation}
\end{theorem}

\begin{proof}
Define finite positive measures on $[0,\infty]$ by
\begin{equation}
 \mu_n(B)=\langle u_n,E_{H_n}(B)u_n\rangle_{\mathcal H_n},
 \qquad
 \mu(B)=\langle u,E_H(B)u\rangle_{\mathcal H}.
 \label{eq:ch11-spectral-measures}
\end{equation}
Corollary~\ref{cor:ch11-continuous-functional-calculus} gives
\begin{equation}
 \int b\,\mathrm d\mu_n\longrightarrow\int b\,\mathrm d\mu
 \label{eq:ch11-spectral-measure-weak}
\end{equation}
for every continuous $b$ on the one-point compactification.  Thus $\mu_n$ converges weakly to $\mu$.  Since \eqref{eq:ch11-boundary-no-spectrum} makes $I$ a continuity set, the portmanteau theorem gives
\begin{equation}
 \mu_n(I)\longrightarrow\mu(I).
 \label{eq:ch11-projection-norm-convergence}
\end{equation}

To identify the weak vector limit, let $v_n\to v$ strongly.  Polarization of the scalar spectral measures of $u_n+i^kv_n$, for $k=0,1,2,3$, yields
\begin{equation}
 \langle v_n,E_{H_n}(I)u_n\rangle_{\mathcal H_n}
 \longrightarrow
 \langle v,E_H(I)u\rangle_{\mathcal H}.
 \label{eq:ch11-projection-weak-vector}
\end{equation}
Therefore $E_{H_n}(I)u_n$ converges weakly to $E_H(I)u$.  Its squared norm equals $\mu_n(I)$ and converges by \eqref{eq:ch11-projection-norm-convergence}.  Proposition~\ref{prop:ch11-strong-characterization} gives strong convergence.
\end{proof} 
\Dtopic{technical.39}{Vacuum projections and low-energy spectra}
\begin{definition}[Vacuum-compatible comparison system]
\label{def:ch11-vacuum-compatible}
A Hilbert comparison system is vacuum compatible if there exists $\mathbf1\in\mathscr C$ such that
\begin{equation}
 \Omega_n=\Phi_n\mathbf1,
 \qquad
 \Omega=\Phi\mathbf1,
 \qquad
 \|\Omega_n\|_{\mathcal H_n}=\|\Omega\|_{\mathcal H}=1,
 \label{eq:ch11-vacuum-core-vector}
\end{equation}
and
\begin{equation}
 H_n\Omega_n=0,
 \qquad
 H\Omega=0.
 \label{eq:ch11-vacuum-zero-energy}
\end{equation}
We write
\begin{equation}
 P_n=|\Omega_n\rangle\langle\Omega_n|,
 \qquad
 P=|\Omega\rangle\langle\Omega|.
 \label{eq:ch11-vacuum-projections}
\end{equation}
\end{definition}

\begin{proposition}[Convergence of vacuum components]
\label{prop:ch11-vacuum-components}
In a vacuum-compatible comparison system, $\Omega_n\to\Omega$ strongly.  If $u_n\rightharpoonup u$, then
\begin{equation}
 \langle\Omega_n,u_n\rangle_{\mathcal H_n}
 \longrightarrow
 \langle\Omega,u\rangle_{\mathcal H}.
 \label{eq:ch11-vacuum-component-weak}
\end{equation}
If $u_n\to u$ strongly, then
\begin{equation}
 P_nu_n\longrightarrow Pu,
 \qquad
 (I-P_n)u_n\longrightarrow(I-P)u
 \quad\text{strongly},
 \label{eq:ch11-projection-strong-convergence}
\end{equation}
and
\begin{equation}
 \|(I-P_n)u_n\|_{\mathcal H_n}
 \longrightarrow
 \|(I-P)u\|_{\mathcal H}.
 \label{eq:ch11-centered-norm-convergence}
\end{equation}
\end{proposition}

\begin{proof}
Strong convergence of $\Omega_n$ follows from Definition~\ref{def:ch11-varying-convergence} with the constant core approximant $\mathbf1$.  Equation~\eqref{eq:ch11-vacuum-component-weak} is the weak-convergence relation evaluated at $\mathbf1$.  If $u_n\to u$ strongly, then the scalar coefficients in
\begin{equation}
 P_nu_n=\Omega_n\langle\Omega_n,u_n\rangle
 \label{eq:ch11-rank-one-projection-limit}
\end{equation}
converge and $\Omega_n\to\Omega$ strongly, so $P_nu_n\to Pu$.  Subtracting from $u_n\to u$ gives convergence of the orthogonal components.  Their norms converge by Proposition~\ref{prop:ch11-strong-characterization}.
\end{proof}

\begin{theorem}[Vacuum convergence from a common Osterwalder-Schrader core]
\label{thm:vacuum-convergence}
Let $\mathscr D$ be a complex vector space with positive semidefinite sesquilinear forms $q_n$ and $q$.  Let $\mathcal H_n$ and $\mathcal H$ be the completions of the quotient spaces by the corresponding null spaces, and write
\begin{equation}
 \Phi_nF=[F]_n,
 \qquad
 \Phi F=[F].
 \label{eq:ch11-os-quotient-maps}
\end{equation} Assume that all these Hilbert completions are separable.
Assume
\begin{equation}
 q_n(F,G)\longrightarrow q(F,G)
 \qquad(F,G\in\mathscr D).
 \label{eq:ch11-os-form-convergence}
\end{equation}
Suppose $\mathbf1\in\mathscr D$ satisfies
\begin{equation}
 q_n(\mathbf1,\mathbf1)=q(\mathbf1,\mathbf1)=1
 \label{eq:ch11-os-vacuum-normalization}
\end{equation}
and represents a zero-energy invariant vector for every cutoff and for the limit.  Then the resulting comparison system is vacuum compatible and the conclusions of Proposition~\ref{prop:ch11-vacuum-components} hold.
\end{theorem}

\begin{proof}
Equation~\eqref{eq:ch11-os-form-convergence} is precisely the inner-product convergence required in Definition~\ref{def:ch11-comparison-system}; quotient images are dense by construction.  Equation~\eqref{eq:ch11-os-vacuum-normalization} gives normalized vectors represented by the common core element, and the assumed invariance gives zero energy.  Proposition~\ref{prop:ch11-vacuum-components} applies.
\end{proof} 
\begin{theorem}[Poincar\'e stability under generalized Mosco convergence]
\label{thm:mosco-gap-proved}
Let $(\mathcal H_n,\mathcal E_n)$ converge to $(\mathcal H,\mathcal E)$ in the generalized Mosco sense, and assume that the comparison system is vacuum compatible.  Suppose there exists $m_*>0$ such that
\begin{equation}
 \mathcal E_n(v)
 \ge
 m_*\|(I-P_n)v\|_{\mathcal H_n}^2
 \qquad
 \bigl(v\in\operatorname{Dom}(\mathcal E_n)\bigr)
 \label{eq:ch11-uniform-poincare}
\end{equation}
for every $n$.  Then
\begin{equation}
 \mathcal E(u)
 \ge
 m_*\|(I-P)u\|_{\mathcal H}^2
 \qquad
 \bigl(u\in\operatorname{Dom}(\mathcal E)\bigr).
 \label{eq:ch11-limit-poincare}
\end{equation}
Consequently,
\begin{equation}
 \ker H=\mathbb C\Omega,
 \qquad
 \operatorname{spec}(H)\subset\{0\}\cup[m_*,\infty).
 \label{eq:ch11-limit-spectral-gap}
\end{equation}
\end{theorem}

\begin{proof}
Fix $u\in\operatorname{Dom}(\mathcal E)$ and choose a Mosco recovery sequence $u_n\to u$ satisfying
\begin{equation}
 \limsup_{n\to\infty}\mathcal E_n(u_n)\le\mathcal E(u).
 \label{eq:ch11-gap-recovery}
\end{equation}
Proposition~\ref{prop:ch11-vacuum-components} gives
\begin{equation}
 \|(I-P_n)u_n\|_{\mathcal H_n}
 \longrightarrow
 \|(I-P)u\|_{\mathcal H}.
 \label{eq:ch11-gap-centered-limit}
\end{equation}
Applying \eqref{eq:ch11-uniform-poincare} and taking the upper limit yields
\begin{align}
 m_*\|(I-P)u\|_{\mathcal H}^2
 &=
 \lim_n m_*\|(I-P_n)u_n\|_{\mathcal H_n}^2
 \notag\\
 &\le
 \limsup_n\mathcal E_n(u_n)
 \le
 \mathcal E(u),
 \label{eq:ch11-gap-transfer-chain}
\end{align}
which proves \eqref{eq:ch11-limit-poincare}.

Since $H\Omega=0$, $\mathbb C\Omega\subset\ker H$.  If $u\in\ker H$, then $u\in\operatorname{Dom}(\mathcal E)$ and $\mathcal E(u)=0$, so \eqref{eq:ch11-limit-poincare} gives $(I-P)u=0$.  Thus the kernel is exactly one-dimensional.  On $P^\perp\mathcal H$, the quadratic form of $H$ is bounded below by $m_*$.  The spectral theorem gives the spectral inclusion in \eqref{eq:ch11-limit-spectral-gap}.
\end{proof}

\begin{corollary}[Semigroup and resolvent bounds]
\label{cor:ch11-limit-semigroup-resolvent-gap}
Under the hypotheses of Theorem~\ref{thm:mosco-gap-proved},
\begin{equation}
 \|e^{-tH}(I-P)\|\le e^{-m_*t}
 \qquad(t\ge0),
 \label{eq:ch11-limit-semigroup-gap}
\end{equation}
and
\begin{equation}
 \|(H+\alpha)^{-1}(I-P)\|
 \le
 \frac{1}{m_*+\alpha}
 \qquad(\alpha>0).
 \label{eq:ch11-limit-resolvent-gap}
\end{equation}
\end{corollary}

\begin{proof}
On the vacuum complement the spectral variable of $H$ belongs to $[m_*,\infty)$.  The inequalities $e^{-tx}\le e^{-tm_*}$ and $(x+\alpha)^{-1}\le(m_*+\alpha)^{-1}$, combined with the spectral theorem, give the result.
\end{proof}

\begin{corollary}[Convergence of low-energy projections]
\label{cor:ch11-low-projection-convergence}
Under the hypotheses of Theorem~\ref{thm:mosco-gap-proved}, let $0<r<m_*$.  Then
\begin{equation}
 E_{H_n}([0,r])=P_n,
 \qquad
 E_H([0,r])=P,
 \label{eq:ch11-low-projections-equal-vacua}
\end{equation}
and, whenever $u_n\to u$ strongly,
\begin{equation}
 E_{H_n}([0,r])u_n\longrightarrow E_H([0,r])u
 \quad\text{strongly}.
 \label{eq:ch11-low-projection-strong}
\end{equation}
\end{corollary}

\begin{proof}
The cutoff Poincar\'e inequality and the spectral theorem imply
$\operatorname{spec}(H_n)\subset\{0\}\cup[m_*,\infty)$ and
$\ker H_n=\operatorname{Ran}P_n$.  The corresponding limiting statements are contained in \eqref{eq:ch11-limit-spectral-gap}.  Thus the spectral projections in \eqref{eq:ch11-low-projections-equal-vacua} are the vacuum projections, and their convergence follows from Proposition~\ref{prop:ch11-vacuum-components}.
\end{proof}

\begin{theorem}[Absence of low-energy spectral pollution]
\label{thm:no-pollution}
Assume the hypotheses of Theorem~\ref{thm:mosco-gap-proved}.  There is no sequence $u_n\in\operatorname{Dom}(\mathcal E_n)$ satisfying
\begin{equation}
 \|u_n\|_{\mathcal H_n}=1,
 \qquad
 P_nu_n=0,
 \label{eq:ch11-orthogonal-cutoff-state}
\end{equation}
and
\begin{equation}
 \liminf_{n\to\infty}\mathcal E_n(u_n)<m_*.
 \label{eq:ch11-no-low-rayleigh}
\end{equation}
Moreover, the limiting operator has no spectrum in $(0,m_*)$, and every spectral projection associated with a compact subset of $(0,m_*)$ vanishes.  These conclusions require neither compact resolvent nor convergence of individual eigenvalues.
\end{theorem}

\begin{proof}
Equation~\eqref{eq:ch11-uniform-poincare} gives $\mathcal E_n(u_n)\ge m_*$ for every sequence satisfying \eqref{eq:ch11-orthogonal-cutoff-state}, contradicting \eqref{eq:ch11-no-low-rayleigh}.  The limiting spectral assertion is exactly \eqref{eq:ch11-limit-spectral-gap}.  If $K\subset(0,m_*)$ is compact and $E_H(K)$ were nonzero, a unit vector in its range would be orthogonal to the vacuum and would have form energy strictly below $m_*$, contradicting \eqref{eq:ch11-limit-poincare}.
\end{proof}

\begin{remark}
\label{rem:ch11-gap-versus-eigenvalues}
Theorem~\ref{thm:mosco-gap-proved} is a statement about the whole limiting vacuum complement.  It remains meaningful when the spectrum above the vacuum is continuous and the Hamiltonian has no compact resolvent.  Convergence of a selected finite-volume eigenvalue is neither necessary nor sufficient for this conclusion.
\end{remark} 
\begin{definition}[Asymptotic compactness]
\label{def:ch11-asymptotic-compactness}
The family $\mathcal E_n$ is asymptotically compact if the following holds along every strictly increasing subsequence of cutoff indices. Writing $n$ for indices in that subsequence, every choice $u_n\in\operatorname{Dom}\mathcal E_n$ satisfying
\begin{equation}
 \sup_n\left(\|u_n\|_{\mathcal H_n}^2+\mathcal E_n(u_n)\right)<\infty
 \label{eq:ch11-asymptotic-compactness-bound}
\end{equation}
has a strongly convergent subsequence.  Generalized Mosco convergence together with asymptotic compactness is called compact Mosco convergence.
\end{definition}

\begin{proposition}[Collective compactness of resolvents]
\label{prop:ch11-resolvent-collective-compactness}
Assume asymptotic compactness and fix $\alpha>0$.  Along every strictly increasing sequence of indices, each norm-bounded choice $f_n\in\mathcal H_n$ has a subsequence for which $G_{n,\alpha}f_n$ converges strongly.
\end{proposition}

\begin{proof}
Let $u_n=G_{n,\alpha}f_n$.  Lemma~\ref{lem:ch11-resolvent-variational} gives
\begin{equation}
 \|u_n\|\le\alpha^{-1}\|f_n\|,
 \qquad
 \mathcal E_n(u_n)
 \le
 \operatorname{Re}\langle f_n,u_n\rangle
 \le
 \alpha^{-1}\|f_n\|^2.
 \label{eq:ch11-compact-resolvent-bound}
\end{equation}
Thus \eqref{eq:ch11-asymptotic-compactness-bound} holds and asymptotic compactness applies.
\end{proof}

\begin{proposition}[Resolvent compactness implies energy compactness]
\label{prop:ch11-resolvent-to-energy-compactness}
Suppose that, for one $\alpha_0>0$ and along every strictly increasing sequence of cutoff indices, every norm-bounded choice $f_n\in\mathcal H_n$ has a subsequence for which $G_{n,\alpha_0}f_n$ converges strongly.  Then the forms $\mathcal E_n$ are asymptotically compact.
\end{proposition}

\begin{proof}
The resolvent identity implies the same collective compactness property for every $\alpha>0$.  Indeed, if $\alpha\ne\alpha_0$, then
\begin{equation}
 G_{n,\alpha}
 =
 G_{n,\alpha_0}
 \left[I+(\alpha-\alpha_0)G_{n,\alpha_0}\right]^{-1},
 \label{eq:ch11-resolvent-identity-collective}
\end{equation}
where the inverse is uniformly bounded when $\alpha>0$ because it is the bounded spectral multiplier $(x+\alpha_0)/(x+\alpha)$.  A bounded input sequence is therefore transformed into another bounded input sequence for $G_{n,\alpha_0}$.

Let $u_n$ satisfy \eqref{eq:ch11-asymptotic-compactness-bound}, and set $C=\sup_n\mathcal E_n(u_n)$.  For $\alpha>0$, define
\begin{equation}
 w_{n,\alpha}=\alpha G_{n,\alpha}u_n.
 \label{eq:ch11-resolvent-smoothing-compactness}
\end{equation}
By spectral calculus,
\begin{align}
 \|u_n-w_{n,\alpha}\|^2
 &=
 \int_{[0,\infty)}
 \left(\frac{x}{x+\alpha}\right)^2
 \,\mathrm d\mu_{u_n}^{(n)}(x)
 \notag\\
 &\le
 \frac1\alpha
 \int_{[0,\infty)}x\,\mathrm d\mu_{u_n}^{(n)}(x)
 \le
 \frac{C}{\alpha}.
 \label{eq:ch11-energy-resolvent-approximation}
\end{align}
Choose $\alpha_k\to\infty$.  Successive extraction and a diagonal argument give a subsequence, again indexed by $n$, such that for every fixed $k$,
\begin{equation}
 w_{n,\alpha_k}\longrightarrow w_k
 \quad\text{strongly}
 \label{eq:ch11-resolvent-smoothed-limits}
\end{equation}
for some $w_k\in\mathcal H$.  For fixed $k,\ell$, strong convergence and \eqref{eq:ch11-energy-resolvent-approximation} give
\begin{equation}
 \|w_k-w_\ell\|_{\mathcal H}
 \le
 C^{1/2}(\alpha_k^{-1/2}+\alpha_\ell^{-1/2}).
 \label{eq:ch11-smoothed-limits-cauchy}
\end{equation}
Hence $w_k$ converges to some $u\in\mathcal H$.

For each $k$, the strong convergence in \eqref{eq:ch11-resolvent-smoothed-limits} permits the choice of $F_k\in\mathscr C$ such that
\begin{equation}
 \|\Phi F_k-w_k\|_{\mathcal H}<2^{-k},
 \qquad
 \limsup_{n\to\infty}
 \|w_{n,\alpha_k}-\Phi_nF_k\|_{\mathcal H_n}<2^{-k}.
 \label{eq:ch11-smoothed-core-approximation}
\end{equation}
It follows that
\begin{equation}
 \limsup_{n\to\infty}
 \|u_n-\Phi_nF_k\|_{\mathcal H_n}
 \le
 C^{1/2}\alpha_k^{-1/2}+2^{-k}.
 \label{eq:ch11-energy-compactness-final}
\end{equation}
At the same time, $\Phi F_k\to u$.  Letting $k\to\infty$ in \eqref{eq:ch11-energy-compactness-final} proves strong convergence of the selected subsequence of $u_n$ to $u$.
\end{proof}

\begin{theorem}[Convergence of discrete eigenvalues]
\label{thm:ch11-eigenvalue-convergence}
Assume compact Mosco convergence and suppose every $H_n$ and $H$ has compact resolvent.  Enumerate the eigenvalues, including multiplicity, by
\begin{equation}
 0\le\lambda_{n,1}\le\lambda_{n,2}\le\cdots,
 \qquad
 0\le\lambda_1\le\lambda_2\le\cdots.
 \label{eq:ch11-eigenvalue-enumeration}
\end{equation}
Then, for every fixed $k$,
\begin{equation}
 \lambda_{n,k}\longrightarrow\lambda_k.
 \label{eq:ch11-eigenvalue-limit}
\end{equation}
If $I$ is a bounded interval whose endpoints belong to the resolvent set of $H$, then the dimensions of the corresponding spectral subspaces are eventually constant and equal to $\dim E_H(I)\mathcal H$.
\end{theorem}

\begin{proof}
Fix $\alpha>0$ and set $R_n=(H_n+\alpha)^{-1}$ and $R=(H+\alpha)^{-1}$.  These are compact positive self-adjoint operators.  Their nonzero eigenvalues, arranged in nonincreasing order, are
\begin{equation}
 r_{n,k}=(\lambda_{n,k}+\alpha)^{-1},
 \qquad
 r_k=(\lambda_k+\alpha)^{-1}.
 \label{eq:ch11-resolvent-eigenvalues}
\end{equation}

For the lower bound, let $e_1,\ldots,e_k$ be orthonormal eigenvectors of $R$ associated with $r_1,\ldots,r_k$.  Choose strongly convergent representatives $e_{n,j}\to e_j$.  Their Gram matrices converge to the identity by Lemma~\ref{lem:ch11-mixed-inner-products}.  Multiplication by the inverse square root of the Gram matrix therefore gives orthonormal vectors $\widetilde e_{n,j}\to e_j$ strongly.  Strong resolvent convergence implies
$R_n\widetilde e_{n,j}\to Re_j=r_je_j$.  The matrix of $R_n$ on the span of these $k$ vectors converges to $\operatorname{diag}(r_1,\ldots,r_k)$.  The min-max principle yields
\begin{equation}
 \liminf_{n\to\infty}r_{n,k}\ge r_k.
 \label{eq:ch11-resolvent-eigenvalue-liminf}
\end{equation}

For the reverse inequality, suppose along a subsequence that $r_{n,k}\ge r_k+\varepsilon$.  Choose orthonormal eigenvectors $e_{n,1},\ldots,e_{n,k}$ of $R_n$ corresponding to its first $k$ eigenvalues.  Since
\begin{equation}
 H_ne_{n,j}=(r_{n,j}^{-1}-\alpha)e_{n,j},
 \label{eq:ch11-cutoff-eigenvector-energy}
\end{equation}
their form energies are uniformly bounded.  Asymptotic compactness and diagonal extraction produce strong limits $e_{n,j}\to e_j$, which remain orthonormal.  After extracting convergent scalar subsequences $r_{n,j}\to\rho_j\ge r_k+\varepsilon$, strong resolvent convergence in
$R_ne_{n,j}=r_{n,j}e_{n,j}$ gives $Re_j=\rho_je_j$.  Thus $R$ would have at least $k$ eigenvalues not smaller than $r_k+\varepsilon$, contradicting the definition of $r_k$.  Therefore
\begin{equation}
 \limsup_{n\to\infty}r_{n,k}\le r_k.
 \label{eq:ch11-resolvent-eigenvalue-limsup}
\end{equation}
The convergence of $r_{n,k}$ and the relation \eqref{eq:ch11-resolvent-eigenvalues} prove \eqref{eq:ch11-eigenvalue-limit}.  The spectral-subspace statement follows because compact resolvent gives only finitely many eigenvalues in $I$, the endpoints contain no limiting eigenvalue, and convergence with multiplicity prevents eigenvalues from entering or leaving $I$ for sufficiently large $n$.
\end{proof}

\begin{remark}
\label{rem:ch11-compactness-not-required-gap}
Theorem~\ref{thm:ch11-eigenvalue-convergence} is useful for finite-volume spectral bands, but it is not the mechanism that transfers the infinite-volume mass gap.  That mechanism is the form inequality of Theorem~\ref{thm:mosco-gap-proved}, which remains valid when the resolvent is noncompact and the spectrum above the vacuum is continuous.
\end{remark} 
The abstract comparison system has a canonical realization when both the cutoff and continuum Hilbert spaces are obtained from a common algebra of positive-time observables.  This avoids imposing an artificial common $L^2$ representation on theories whose configuration spaces and null spaces depend on the cutoff.  The relevant reconstruction framework originates in the Osterwalder-Schrader theory \cite{r8,r9}.

\Dtopic{technical.40}{Reconstruction of the form from physical time}
\begin{theorem}[Comparison system from convergent Osterwalder-Schrader forms]
\label{thm:comparison-maps}
Let $\mathscr D_+$ be a complex vector space and let $q_n$ and $q$ be positive semidefinite sesquilinear forms on $\mathscr D_+$.  Assume
\begin{equation}
 q_n(F,G)\longrightarrow q(F,G)
 \qquad(F,G\in\mathscr D_+).
 \label{eq:ch11-os-core-convergence}
\end{equation}
Let $\mathcal H_n$ and $\mathcal H$ be the Hilbert completions of
$\mathscr D_+/\mathcal N_n$ and $\mathscr D_+/\mathcal N$, where
\begin{equation}
 \mathcal N_n=\{F:q_n(F,F)=0\},
 \qquad
 \mathcal N=\{F:q(F,F)=0\}.
 \label{eq:ch11-os-null-spaces}
\end{equation} Assume that all these Hilbert completions are separable.
Then
\begin{equation}
 \Phi_nF=[F]_n,
 \qquad
 \Phi F=[F]
 \label{eq:ch11-os-comparison-maps}
\end{equation}
defines a Hilbert comparison system.
\end{theorem}

\begin{proof}
The quotient images are dense in the corresponding completions.  Their inner products satisfy
\begin{equation}
 \langle\Phi_nF,\Phi_nG\rangle_{\mathcal H_n}=q_n(F,G),
 \qquad
 \langle\Phi F,\Phi G\rangle_{\mathcal H}=q(F,G).
 \label{eq:ch11-os-inner-products}
\end{equation}
Thus \eqref{eq:ch11-os-core-convergence} is exactly the convergence condition in Definition~\ref{def:ch11-comparison-system}.  Compatibility of the cutoff null spaces is not required.  If $F\in\mathcal N$, then $\|[F]_n\|^2=q_n(F,F)\to0$, which is the appropriate asymptotic identification.
\end{proof}

\begin{theorem}[Mosco convergence from physical-time matrix elements]
\label{thm:mosco}
In the setting of Theorem~\ref{thm:comparison-maps}, let
$S_n(t)=e^{-tH_n}$ and $S(t)=e^{-tH}$ be self-adjoint contraction semigroups.  Assume that, for every $F,G\in\mathscr D_+$ and every $t\ge0$,
\begin{equation}
 \langle\Phi_nF,S_n(t)\Phi_nG\rangle_{\mathcal H_n}
 \longrightarrow
 \langle\Phi F,S(t)\Phi G\rangle_{\mathcal H}.
 \label{eq:ch11-os-time-matrix-convergence}
\end{equation}
Then $S_n(t)$ converges strongly to $S(t)$ on every strongly convergent sequence for each $t>0$.  Consequently, the forms of $H_n$ converge to the form of $H$ in the generalized Mosco sense.
\end{theorem}

\begin{proof}
Fix $G\in\mathscr D_+$ and $t>0$.  Equation~\eqref{eq:ch11-os-time-matrix-convergence} and contractivity show that $S_n(t)\Phi_nG$ converges weakly to $S(t)\Phi G$.  Self-adjointness and the semigroup law give
\begin{align}
 \|S_n(t)\Phi_nG\|^2
 &=
 \langle\Phi_nG,S_n(2t)\Phi_nG\rangle
 \notag\\
 &\longrightarrow
 \langle\Phi G,S(2t)\Phi G\rangle
 =
 \|S(t)\Phi G\|^2.
 \label{eq:ch11-os-semigroup-norm}
\end{align}
Proposition~\ref{prop:ch11-strong-characterization} therefore gives strong convergence on the core.

Let $u_n\to u$ strongly.  Choose $G_j\in\mathscr D_+$ such that $\Phi G_j\to u$ and
\begin{equation}
 \lim_{j\to\infty}\limsup_n
 \|u_n-\Phi_nG_j\|=0.
 \label{eq:ch11-os-strong-core-approximation}
\end{equation}
Since the semigroups are contractions,
\begin{equation}
 \|S_n(t)u_n-S_n(t)\Phi_nG_j\|
 \le\|u_n-\Phi_nG_j\|,
 \qquad
 \|S(t)u-S(t)\Phi G_j\|
 \le\|u-\Phi G_j\|.
 \label{eq:ch11-os-contraction-extension}
\end{equation}
Strong convergence on the core, followed by $j\to\infty$, proves convergence on arbitrary strongly convergent vectors.  Theorem~\ref{thm:ch11-mosco-semigroup-equivalence} then gives generalized Mosco convergence.
\end{proof}

\begin{corollary}[Osterwalder-Schrader criterion for vacuum convergence]
\label{cor:ch11-os-vacuum-criterion}
Assume the hypotheses of Theorem~\ref{thm:mosco}.  If there is $\mathbf1\in\mathscr D_+$ such that
\begin{equation}
 q_n(\mathbf1,\mathbf1)=q(\mathbf1,\mathbf1)=1,
 \qquad
 S_n(t)\Phi_n\mathbf1=\Phi_n\mathbf1,
 \qquad
 S(t)\Phi\mathbf1=\Phi\mathbf1,
 \label{eq:ch11-os-invariant-vacuum}
\end{equation}
then the vacuum vectors and vacuum projections converge as in Theorem~\ref{thm:vacuum-convergence}.
\end{corollary}

\begin{proof}
The common core element $\mathbf1$ represents normalized invariant zero-energy vectors.  Theorem~\ref{thm:vacuum-convergence} applies.
\end{proof} 
The preceding functional-analytic arguments establish the implications of their stated hypotheses.  Their application to the cutoff removal in Yang-Mills theory requires convergence of the physical-time Osterwalder-Schrader matrix elements and a lower bound on the physical quadratic forms that is uniform in the lattice spacing, spatial volume, and renormalization depth.  Equal-time convergence alone does not determine the Hamiltonian generator; the full physical-time semigroup on a dense core is the relevant object.

\begin{hypothesis}[Physical-time Osterwalder-Schrader convergence]
\label{hyp:ch11-YM-OS-convergence}
For the same selected stationary cutoff states, spatial limits, and continuum subsequence as in Appendix~\ref{ch:continuum}, there exists a common unital complex algebra \(\mathscr C=\mathscr D_+\) of bounded gauge-invariant positive-time cylinder observables, with the stated reflection and physical-time translation actions. The cutoff forms \(q_a(F,G)=\omega_a((\Theta_{\mathrm{cyl}}F)G)\) and limiting form \(q(F,G)=\omega((\Theta_{\mathrm{cyl}}F)G)\) are positive semidefinite. Their quotient completions \(\mathcal H_a\) and \(\mathcal H\) are separable, and the quotient images of \(\mathscr C\) are norm dense in the full intended physical spaces at every cutoff and at the limit. The selected states and the physical-time normalization define strongly continuous self-adjoint contraction semigroups \(S_a(t)=e^{-tH_a}\) and \(S(t)=e^{-tH}\), whose closed forms are \(\mathcal E_a\) and \(\mathcal E\). No all-Schwartz moment bound or probability law for unflowed local composite fields is required to define this bounded-algebra comparison package. They satisfy
\begin{equation}
 q_a(F,G)\longrightarrow q(F,G)
 \label{eq:ch11-YM-os-form}
\end{equation}
and
\begin{equation}
 \langle[F]_a,S_a(t)[G]_a\rangle_{\mathcal H_a}
 \longrightarrow
 \langle[F],S(t)[G]\rangle_{\mathcal H}
 \label{eq:ch11-YM-time-semigroup}
\end{equation}
for every $F,G\in\mathscr D_+$ and every fixed physical time $t\ge0$.  The constant observable belongs to $\mathscr D_+$, has unit norm in every form, and represents the invariant vacuum. In the combined application with Hypothesis~\ref{hyp:ch12-OS-package}, temporarily denote this limiting bounded-algebra realization by \((\mathcal H_{\mathrm b},H_{\mathrm b},\Omega_{\mathrm b})\). A vacuum-preserving unitary \(W_{\mathrm{loc}}\) onto the separately reconstructed local-field Hilbert space, intertwining the full physical-time semigroups, is an additional matching premise, not a conclusion of bounded-cylinder convergence or of moments of the regularized family \(\mathcal J_{\mathrm{reg}}\). The matching uses the same selected stationary cutoff states, spatial limits, continuum subsequence, and physical-time normalization. The bounded algebra and the local Borchers-Uhlmann algebra are distinct algebras; generation of the full intended physical sector and reconstruction of any additional local fields remain explicit requirements. No factorial estimate for regularized observables identifies their completion with that of unflowed local fields, and no positive fixed-resolution regularization supplies this unitary or the optional strong bounded-net condition.
\end{hypothesis}

\begin{hypothesis}[Cutoff-uniform dense-core decay]
\label{hyp:ch11-YM-uniform-gap}
\begingroup{}
For every cutoff theory in the family of Hypothesis~\ref{hyp:ch11-YM-OS-convergence} there is a normalized vacuum vector \(\Omega_a\) with
\begin{equation}
 P_a=E_{H_a}(\{0\})=|\Omega_a\rangle\langle\Omega_a|,
\end{equation}
and a norm-dense gauge-invariant subspace
\(\mathcal D_a\subset(I-P_a)\mathcal H_a\).  There exists \(m_*>0\),
independent of lattice spacing, spatial volume, and renormalization depth,
such that for every \(v\in\mathcal D_a\) there is a finite constant
\(C_{a,v}\geq0\) satisfying
\begin{equation}
 \langle v,e^{-tH_a}v\rangle
 \leq C_{a,v}e^{-m_*t}
 \qquad(t\geq0).
 \label{eq:ch11-YM-dense-core-decay}
\end{equation}
The constants \(C_{a,v}\) need not be uniform.  By
\Cref{prop:dense-gap-criterion,thm:gap-equivalences}, this hypothesis implies
the cutoff physical-form bound
\endgroup{}
\begin{equation}
 \mathcal E_a(u)
 \ge
 m_*\|(I-P_a)u\|_{\mathcal H_a}^2
 \qquad
 \bigl(u\in\operatorname{Dom}(\mathcal E_a)\bigr).
 \label{eq:ch11-YM-uniform-coercivity}
\end{equation}
\end{hypothesis}

\begin{theorem}[Conditional Yang-Mills spectral interface]
\label{thm:ch11-YM-spectral-interface}
Assume Hypotheses~\ref{hyp:ch11-YM-OS-convergence} and \ref{hyp:ch11-YM-uniform-gap}.  Then the cutoff physical Hilbert spaces and the continuum physical Hilbert space form a vacuum-compatible comparison system.  The cutoff Hamiltonian forms converge to the continuum Hamiltonian form in the generalized Mosco sense, the vacuum projections converge on strongly convergent vectors, and
\begin{equation}
 \ker H=\mathbb C\Omega,
 \qquad
 \operatorname{spec}(H)\subset\{0\}\cup[m_*,\infty).
 \label{eq:ch11-YM-continuum-gap}
\end{equation}
Furthermore,
\begin{equation}
 \|e^{-tH}(I-P)\|\le e^{-m_*t}
 \qquad(t\ge0),
 \label{eq:ch11-YM-continuum-semigroup}
\end{equation}
and the low-energy spectral projections converge to the vacuum projection on every interval $[0,r]$ with $0<r<m_*$.  If, in addition, the convergence is compact Mosco convergence and every cutoff Hamiltonian and the continuum Hamiltonian have compact resolvent, then every isolated finite-multiplicity eigenvalue of the continuum Hamiltonian is obtained as a limit of cutoff eigenvalues with multiplicity.
\end{theorem}

\begin{proof}
Hypothesis~\ref{hyp:ch11-YM-OS-convergence} and Theorem~\ref{thm:comparison-maps} construct the comparison system.  Theorem~\ref{thm:mosco} gives generalized Mosco convergence, and Corollary~\ref{cor:ch11-os-vacuum-criterion} gives convergence of the vacuum vectors and projections.  Hypothesis~\ref{hyp:ch11-YM-uniform-gap} and \Cref{prop:dense-gap-criterion,thm:gap-equivalences} first give the cutoff form inequality \eqref{eq:ch11-YM-uniform-coercivity}; Theorem~\ref{thm:mosco-gap-proved} then gives \eqref{eq:ch11-YM-continuum-gap}.  Corollaries~\ref{cor:ch11-limit-semigroup-resolvent-gap} and \ref{cor:ch11-low-projection-convergence} give \eqref{eq:ch11-YM-continuum-semigroup} and low-energy projection convergence.  Under the additional compact Mosco and compact-resolvent hypotheses, Theorem~\ref{thm:ch11-eigenvalue-convergence} gives convergence of isolated discrete spectral data.
\end{proof}

\begin{corollary}[Interface with Osterwalder-Schrader reconstruction]
\label{cor:ch11-reconstruction-interface}
Suppose the continuum Schwinger functions satisfy the complete Osterwalder-Schrader reconstruction hypotheses and the reconstructed physical-time semigroup is the semigroup $S(t)$ in Hypothesis~\ref{hyp:ch11-YM-OS-convergence}. Assume also that $(I-P)\mathcal H\ne\{0\}$, where $P=|\Omega\rangle\langle\Omega|$.  Under both Hypotheses~\ref{hyp:ch11-YM-OS-convergence} and~\ref{hyp:ch11-YM-uniform-gap}, the reconstructed Hamiltonian has a unique vacuum and a physical mass gap at least $m_*$.  No convergence statement for a dimensionless one-step transfer gap is required.
\end{corollary}

\begin{proof}
Osterwalder-Schrader reconstruction identifies the physical-time semigroup with $e^{-tH}$ on the reconstructed Hilbert space.  The spectral statement \eqref{eq:ch11-YM-continuum-gap}, together with the nonzero vacuum complement, gives the asserted physical mass gap.  Since $t$ is physical time, $m_*$ has the dimension of physical energy.
\end{proof}

\begin{remark}[Model-dependent obligations]
\label{rem:ch11-model-dependent-content}
The section proves the complete abstract implication from physical-time Osterwalder-Schrader convergence and common-rate dense-core decay to a continuum spectral gap.  It does not prove Hypotheses~\ref{hyp:ch11-YM-OS-convergence} and \ref{hyp:ch11-YM-uniform-gap}.  The first requires the continuum compactness, Euclidean-axiom, and time-translation identification developed in Appendices~\ref{ch:continuum} and~\ref{ch:reconstruction}.  The second is the ultraviolet-to-infrared mass-generation estimate isolated in Appendix~\ref{ch:uvir}; by \Cref{prop:dense-gap-criterion} it self-improves to cutoff-uniform coercivity.  They are dynamical statements about four-dimensional Yang-Mills theory and do not follow from Mosco convergence alone.
\end{remark}

\section{Local reconstruction and identification of physical time}
\label{ch:reconstruction}
\bookmark[level=1,dest=appendix.M]{Appendix M. Local reconstruction and identification of physical time}
\begingroup
\hypertarget{support.letter7}{}
\topic{guide.25}{The physical Hilbert space of local fields}
\hypertarget{proof.rev.topic.11.1}{}\sresult{definition.13.4}{Definition S13.4 (reflection and the physical completion)}
Let $\Delta_n=\bigcup_{i<j}\{x_i=x_j\}$ and set
\begin{equation}
  \mathcal S_n^\circ=
  \{f\in\mathcal S((\mathbb R^4)^n):
       (\partial^\beta f)|_{\Delta_n}=0\ \text{for all multi-indices }\beta\}.
\end{equation}
The finite observable labels carry their specified tensor reflection and conjugation. Denote the prescribed Euclidean extension on all Schwartz tests by $\widetilde S$ and its restriction by $S^\circ$. In the span $\mathcal D_{\rm ord}$ of the unit and test tensors with successive insertions in disjoint, strictly ordered compact positive-time intervals, $q(F,G)=S^\circ((\Theta F)G)$ is well defined. Indeed every argument of this product stays away from the coincidence diagonals. Compact smooth tests supported in the open ordered-time simplex are approximated by sums of such tensors. Quotient by the null space of $q$ and complete in the resulting norm to obtain $\mathcal H_{\rm loc}$. The larger positive-time polynomial algebra $\mathcal B_+$ has a reflected pairing from $\widetilde S$. When this is positive its quotient completion is $\mathcal H_{\rm ext}$. The ordered-core inclusion is isometric. Density of its range identifies the two Hilbert spaces. Identifying their time evolutions also requires agreement of the semigroups on the common core.

\sresult{definition.13.6}{Definition S13.6 (reconstructible Schwinger family)}
Take $\widetilde S_0=1$. Require temperedness for each component, Euclidean covariance with the prescribed tensor indices, bosonic permutation symmetry including the contact extension, reflection positivity, and clustering at large translations of bounded supports as in \hyperref[eq:ch12-euclidean-cluster]{(\ref*{eq:ch12-euclidean-cluster})}. For a continuous Hilbertian seminorm $p$ on the finite sum of field test spaces and common constants $A,B\geq1$, require
\begin{equation}
 |\widetilde S_n(f_1,\ldots,f_n)|\le A B^n n!\prod_{j=1}^n p(f_j),\qquad n\ge1 .
\end{equation}
Permutation symmetry enters the proof of local commutativity on a common invariant domain. Strong commutation of unbounded closures is a separate matter.

\sresult{theorem.13.7}{Theorem S13.7 (reconstruction on coincidence-flat tests)}
The restrictions $S_n^\circ$ of such a family determine a cyclic Wightman theory up to unitary equivalence, with Euclidean Green functions equal to $S_n^\circ$ on $\mathcal S_n^\circ$. To apply the reconstruction theorem, restrict the covariance, symmetry and cluster identities to that space and reflection positivity to the ordered core. For a finite field family the continuous seminorm $p$ is bounded by a constant times one fixed Schwartz norm. The resulting bound on products of tests implies the sufficient growth condition $E0''$ of \href{https://doi.org/10.1007/BF01608978}{Osterwalder and Schrader, II, sec.~IV.1, eq.~(4.2)}. Reconstruction gives tempered operator-valued fields on a common invariant dense domain, spacelike commutativity there, positive-energy Poincar\'e covariance, and the normalized vacuum. Clustering gives uniqueness of the translation-invariant vacuum. The ordered-time completion carries the cyclic physical representation.

Consider centered Gaussian white noise with covariance $c\,\delta(x-y)$, $c>0$. Independence of the positive and reflected negative half-spaces makes the reflected polynomial pairing the product of the two means, conjugated in the first argument. The quotient is one-dimensional and the centered reconstructed field has vanishing two-point function. Nevertheless its prescribed Euclidean two-point distribution on unrestricted tests is $c\,\delta$. Reflection positivity, factorization at separated supports and the factorial estimate (by Wick's rule) hold in this example. It shows exactly where a prescription for contact terms enters.

\sresult{theorem.13.13}{Theorem S13.13 (equivalent spectral tests)}
Let $H\geq0$ be self-adjoint, let $P$ be its full zero-energy projection and fix $m>0$. Each of four bounds characterizes the exclusion of spectrum in $(0,m)$, namely $\|H^{1/2}u\|^2\ge m\|(I-P)u\|^2$ on the form domain, $\|e^{-tH}(I-P)\|\le e^{-mt}$ for $t\ge0$, $\|(H+\alpha)^{-1}(I-P)\|\le(m+\alpha)^{-1}$ for all $\alpha>0$, and $\int_0^\infty\langle u,e^{-tH}u\rangle\,dt\le m^{-1}\|u\|^2$ on $P^\perp\mathcal H$ (where $P^\perp=I-P$).
The spectral theorem gives all four inequalities. For the last, Tonelli's theorem integrates the positive kernel to $1/\lambda$. Conversely, for a vector in the range of $E_H((0,r])$ with $0<r<m$, each inequality forces its norm to vanish. On this range the form is at most $r$ times the squared norm, the semigroup norm on the vector is bounded below by $e^{-rt}$ times its norm, and the susceptibility and resolvent have the corresponding spectral lower bounds. Exhaust $(0,m)$ by these intervals. The statement allows $P=I$; a physical mass threshold requires $P\ne I$.

\sresult{theorem.13.30}{Theorem S13.30 (local reconstruction)}
For the local input of \sref{hypothesis.13.29}{S13.29}, S13.7 gives a nontrivial observable Wightman theory. The time generator $H_{\rm loc}$ is nonnegative, the translation representation has joint spectrum in the closed forward cone, and the local polynomial fields are cyclic on the vacuum. The additional self-adjointness, strong-commutation and cyclicity conditions in \sref{definition.2.13}{S2.13} give the bounded local net when imposed. For the combined spectral application the matching data are a unitary onto the full physical local space with

\begin{equation}
 W_{\rm loc}:\mathcal H_b\longrightarrow\mathcal H_{\rm loc},\qquad
 W_{\rm loc}\Omega_b=\Omega_{\rm loc},\qquad
 W_{\rm loc}e^{-tH_b}=e^{-tH_{\rm loc}}W_{\rm loc}\quad(t\ge0).
 \tag{\stagdest{equation.13.94}S13.94}\label{proof.folio:equation.13.94}
\end{equation}
The Euclidean time translation $\tau_t$ acts on the ordered-time core by

\begin{equation}
 e^{-tH_{\rm loc}}[G]=[\tau_tG],\qquad
 \langle[F],e^{-tH_{\rm loc}}[G]\rangle
    =S^\circ((\Theta F)\tau_tG)
    =\widetilde S((\Theta F)\tau_tG),\quad t\ge0 .
 \tag{\stagdest{equation.13.95}S13.95}\label{proof.folio:equation.13.95}
\end{equation}
This is the semigroup supplied by reconstruction; contractivity extends the action to the completion. Identifying a representative from a larger extension quotient requires the compatibility in S13.4. If the physical time matrix elements factorize at infinity on a dense core, the strong limit $e^{-tH_{\rm loc}}\to E_{H_{\rm loc}}(\{0\})$ gives a rank-one zero-energy projection.

\sresult{theorem.13.31}{Theorem S13.31 (transport of the gap to the physical fields)}
Assume S13.29 and \sref{hypothesis.12.37}{S12.37} and \sref{hypothesis.12.38}{S12.38} on the same family. Write $H=H_{\rm loc}$, $\Omega=\Omega_{\rm loc}$, $P=|\Omega\rangle\langle\Omega|$ and $\mathcal E$ for the form of $H$. The comparison of cutoff forms converges in the generalized Mosco sense to $\mathcal E$; the vacuum projections are compatible. In particular

\begin{equation}
 \mathcal E(u)\geq m_*\|(I-P)u\|^2,\qquad
 u\in\operatorname{Dom}(H^{1/2}).
 \tag{\stagdest{equation.13.96}S13.96}\label{proof.folio:equation.13.96}
\end{equation}
The constant vector is invariant. The bound on its orthogonal complement gives

\begin{equation}
 \ker H=\mathbb C\Omega,\qquad
 \operatorname{spec}(H)\subset\{0\}\cup[m_*,\infty).
 \tag{\stagdest{equation.13.97}S13.97}\label{proof.folio:equation.13.97}
\end{equation}
Indeed, the semigroup law in (S13.94) identifies the generators by strong differentiation at zero,

\begin{equation}
 W_{\rm loc}e^{-tH_b}=e^{-tH_{\rm loc}}W_{\rm loc}\quad(t\ge0),
 \qquad W_{\rm loc}H_bW_{\rm loc}^*=H_{\rm loc}.
 \tag{\stagdest{equation.13.98}S13.98}\label{proof.folio:equation.13.98}
\end{equation}
Applying $W_{\rm loc}^*$ gives the reverse inclusion. Hence $\operatorname{Dom}(H_{\rm loc})=W_{\rm loc}\operatorname{Dom}(H_b)$. Now \sref{theorem.12.39}{S12.39} applies on $\mathcal H_b$. Its cutoff decay on a dense centered core excludes positive spectral weight below $m_*$ on every cutoff vacuum complement. Recovery passes the resulting bound to the complement of the limiting constant. Transport by $W_{\rm loc}$ preserves the comparison scalar products, strong and weak convergence, the vacuum projections and both form inequalities. This proves (S13.96) for the physical space. The rate can be taken from S11.25 when its diagonal estimate is available on a dense centered core for these same Hamiltonians.

\sresult{theorem.13.32}{Theorem S13.32 (positive physical mass threshold)}
Under S13.31, S13.29 supplies a nonzero state orthogonal to the vacuum. The spectral inclusion therefore gives a physical threshold at least $m_*$. For arbitrary $u,v$ the difference between $\langle u,e^{-tH}v\rangle$ and its vacuum contribution is bounded by $e^{-m_*t}\|(I-P)u\|\,\|(I-P)v\|$. This follows by applying S13.13 on the vacuum complement. Every joint energy-momentum spectral point has energy coordinate in $\operatorname{spec}(H)$, so none has energy strictly between zero and $m_*$.

\sresult{corollary.13.33}{Corollary S13.33 (susceptibility)}
For a local observable $A$ on the common polynomial domain containing $\Omega$, or for an observable in the bounded net when it exists, put $\psi_A=(A-\langle\Omega,A\Omega\rangle)\Omega$. Its vacuum component vanishes. S13.13 gives
$\int_0^\infty\langle\psi_A,e^{-tH}\psi_A\rangle\,dt\le m_*^{-1}\|\psi_A\|^2$.

\sresult{proposition.13.35}{Proposition S13.35 (an alternative from continuum clustering)}
Let the bounded state of S11.26 have common rate $m_{\rm cl}$. Assume S13.29, positivity of its bounded reflected pairing, a vacuum-preserving unitary from its completion onto the local reconstruction, the physical-time matrix identity there for compact cylinders, and density of their centered images in the entire local vacuum complement. Then $\ker H=\mathbb C\Omega$ and $\operatorname{spec}(H)\subset\{0\}\cup[m_{\rm cl},\infty)$. Indeed, let $\omega(F)=0$ and choose $s$ beyond the compact positive-time support of $F$. The shifted reflection $\widetilde F=\tau_s\Theta_{\rm cyl}F$ is also centered, bounded and positive-time. By matching and stationarity the diagonal physical matrix element of $W_{\rm loc}[F]$ at time $t$ equals $\omega(\widetilde F\,\tau_{t+s}F)$. It is bounded in absolute value by $C_{\widetilde F,F}e^{-m_{\rm cl}(t+s)}$. A spectral component in $[0,r]$ for $0<r<m_{\rm cl}$ would contribute at least $e^{-rt}$ times its squared norm. Taking $t\to\infty$ excludes that component for every such centered vector. Density rules out both additional zero modes and any spectrum in $(0,m_{\rm cl})$. This proof uses the continuum state and its matching directly.

\sresult{theorem.13.36}{Theorem S13.36 (conditional Yang-Mills construction)}
Assume S13.29, S12.37 and S12.38. S13.30 gives the relativistic theory of the local observable fields and S13.29 identifies their gauge group, short-distance normalization, stress tensor and pure Yang-Mills content. The local reflected witness makes the physical vacuum complement nonzero. By S13.31 the vacuum is simple and

\begin{equation}
 \operatorname{spec}(H)\subset\{0\}\cup[m_*,\infty).
 \tag{\stagdest{equation.13.114}S13.114}\label{proof.folio:equation.13.114}
\end{equation}
The lower bound concerns every state generated by the local observables in the vacuum representation. The existence of the required distributions on the chosen Wilson trajectory and their identification with the comparison space enter as hypotheses.

\topic{guide.33}{Physical time on the local-field Hilbert space}
\sresult{hypothesis.13.29}{Hypothesis S13.29 (physical reconstruction and time matching)}
Use the local Schwinger family of S11.43 on the same stationary states, spatial and continuum subsequences and physical time units as the cutoff comparison. Choose the prescribed complexified tensor labels and check the normalization, conjugation, covariance, permutation symmetry, reflection positivity, locality compatibility, clustering and growth of S13.6. The specified extension $\widetilde S$ must define the normalized continuous functional on the full finite polynomial Borchers-Uhlmann algebra, with $S_{\rm YM}(A)=S_{\rm loc}(A)$ and $S_{\rm YM}(\Theta_{\rm BU}A)=S_{\rm loc}(\Theta_{\rm loc}A)$ for its prescribed renormalized values. These identities include the contact terms. The reconstruction theorem applies to their common restriction to coincidence-flat tests. Require the nontriviality, operator content, stress-energy, ultraviolet and regulator-removal conditions of S11.43 for pure Yang-Mills theory with the chosen compact simple group.

For use with \sref{hypothesis.12.37}{S12.37}, exhibit the unitary in \sref{equation.13.94}{(S13.94)} from the full bounded-observable completion onto the full cyclic local-field space, identifying vacua and physical-time semigroups. Show that the chosen field labels generate the intended physical sector; include additional local labels if that generation requires them. If matching uses the larger quotient of the full Euclidean extension, prove ordered-core density and time compatibility there, or provide an independent identification with the physical Wightman completion implementing the stated observables. For the direct clustering argument of \sref{proposition.13.35}{S13.35}, one also needs a positive bounded reflected pairing, the matched physical-time matrix elements on compact cylinders and density of their centered images in the full local vacuum complement. The existence of the regularized probability law alone supplies none of these identifications.

\topic{proof.detail.continuum.witnesses}{Local nontriviality and truncated correlations}
Let $\Omega$ be the vacuum of the physical local Hilbert space reconstructed from the specified Schwinger family $S$. Local nontriviality requires a bounded open region $O$ for which the closure of
$\mathfrak A_{\rm obs}(O)\Omega$ contains a vector outside $\mathbb C\Omega$. Here $\mathfrak A_{\rm obs}(O)$ is the local polynomial algebra on the common invariant domain $\mathcal D$ containing $\Omega$. Let $A$ be a symmetric element preserving this domain. If
\begin{equation*}
 \langle\Omega,A^2\Omega\rangle-\langle\Omega,A\Omega\rangle^2>0,
\end{equation*}
then the centered operator $A_0=A-\langle\Omega,A\Omega\rangle I$ satisfies $A_0\Omega\ne0$. Indeed the left-hand side is the Hilbert-space norm squared of $A_0\Omega$, and $\langle\Omega,A_0\Omega\rangle=0$. In particular the positive spectrum in the conditional construction is nonempty. Before reconstruction, the corresponding norm must be evaluated with time reflection. A positive variance under the Euclidean probability law excludes a point mass on field space. The reflected norm determines whether the insertion survives the OS quotient.

Interaction nontriviality concerns a specified generating family of fields. To describe the test, let $\Pi_n$ be the set of partitions of $\{1,\dots,n\}$. Truncated Schwinger functionals are defined recursively by $S_1^T=S_1$ and
\begin{equation*}
 S_n(f_1,\ldots,f_n)=
 \sum_{\pi\in\Pi_n}\prod_{D\in\pi}
       S^T_{|D|}\big((f_j)_{j\in D}\big),
\end{equation*}
where the arguments inside a block retain the order of their indices. For a centered generalized-free family the terms of order other than two vanish \cite{r10,r23}. The witness in Lemma~\sref{lemma.2.18}{S2.18} consists of local gauge-invariant field labels and test functions with mutually disjoint supports, for some $n\geq3$, such that
\begin{equation*}
 S_n^T(f_1,\ldots,f_n)\ne0.
\end{equation*}
Disjoint supports ensure that every distribution supported on a pair-coincidence diagonal vanishes on the test tuple. Thus contact terms alone cannot account for this witness. The interpretation of the nonzero truncated correlation depends on the field labels. For example, in a free centered Gaussian scalar theory with two-point function $C$, the Wick square has third truncated function $8C(x-y)C(y-z)C(z-x)$ at distinct points. Thus a higher truncated function detects non-Gaussianity of the specified fields. Identifying them with Yang-Mills observables uses the additional field content, identities and normalizations in Hypothesis~\sref{hypothesis.11.43}{S11.43}.

For observables at fixed physical resolution, Hypothesis~\sref{hypothesis.11.35}{S11.35} requires that a centered positive-time polynomial observable have reflected norm squared bounded below uniformly for sufficiently small cutoff. The magnitude of a higher truncated regularized correlation on a specified test tuple also has a uniform positive lower bound. Reflection positivity and convergence of the requisite polynomial moments then preserve both witnesses in the regularized limit. The first lower bound creates a nonzero vector orthogonal to the regularized vacuum. The second excludes a Gaussian joint law. This test uses the ordinary probability law only on the regularized family for which that law was constructed. To reach the local conclusion of Theorem~\sref{theorem.13.36}{S13.36} one must supply the corresponding positive local reflected norm, separated-support local interaction witness and the matching required in Hypothesis~\sref{hypothesis.11.43}{S11.43}. Coincident products and their derivatives as the resolution tends to zero require the separate local renormalization prescription.
\endgroup
\Dtopic{full.13}{Schwinger distributions and the local physical space}
The Euclidean construction of a quantum gauge theory is complete only after the limiting correlation functions have been converted into a Hilbert-space theory with positive energy, local observables, an invariant vacuum, and a self-adjoint Hamiltonian.  Reflection positivity is the decisive input in this conversion, but it is not by itself the full reconstruction theorem.  Temperedness, Euclidean covariance, symmetry, locality compatibility, a reconstruction-level growth condition, and clustering are also required.  The corrected Osterwalder-Schrader theorem provides the analytic continuation from such Euclidean data to a Wightman theory \cite{r8,r9,Glaser1974,Zinoviev1995}.  The present section formulates that passage in the observable gauge-invariant setting and proves the spectral statements needed to turn a cutoff-uniform physical Poincar\'e inequality into a continuum mass gap.

The main functional-analytic conclusions are unconditional.  First, the mass gap of a nonnegative Hamiltonian is characterized equivalently by a spectral lower bound, a quadratic-form inequality, physical-time semigroup decay, a resolvent estimate, and a uniform bound on integrated Euclidean correlations.  Second, clustering on a dense Osterwalder-Schrader core is shown to be equivalent to uniqueness of the vacuum.  Third, generalized Mosco convergence together with convergence of the vacuum vectors transfers a cutoff-uniform Poincar\'e inequality to the continuum form and excludes spectral pollution below the limiting threshold.  The application to four-dimensional Yang-Mills theory remains conditional on the model-dependent continuum and ultraviolet-to-infrared estimates formulated in the preceding sections.  These conditions are stated explicitly and are not absorbed into the reconstruction argument.
Let \(\mathcal I\) be a finite set of bosonic observable labels.  For each \(\alpha\in\mathcal I\), let \(V_\alpha\) be a finite-dimensional complex Hilbert space with a fixed conjugation \(C_\alpha\), carrying a continuous representation \(\rho_\alpha\) of \(SO(4)\).  Let \(j_\alpha:V_\alpha\to V_\alpha\) satisfy
\begin{equation}
 j_\alpha\ \text{is antiunitary},
 \qquad
 j_\alpha^2=I.
 \label{eq:ch12-explicit-fibre-involution}
\end{equation}
These maps are assumed compatible with Euclidean time reflection in the sense that
\begin{equation}
 j_\alpha\rho_\alpha(R)j_\alpha^{-1}
 =
 \rho_\alpha(\theta R\theta)
 \qquad
 \bigl(R\in SO(4)\bigr),
 \label{eq:ch12-reflection-covariance-fibres}
\end{equation}
where \(\theta(x_0,\mathbf x)=(-x_0,\mathbf x)\).  The finite direct sum
\begin{equation}
 \mathscr E
 =
 \bigoplus_{\alpha\in\mathcal I}
 \mathcal S(\mathbb R^4;V_\alpha)
 \label{eq:ch12-test-space}
\end{equation}
is a nuclear Fr\'echet space in its standard Schwartz topology.  Euclidean translations and rotations act continuously on \(\mathscr E\).  Time reflection acts anti-linearly by
\begin{equation}
 (\theta f)_\alpha(x)
 =
 j_\alpha f_\alpha(\theta x).
 \label{eq:ch12-test-reflection}
\end{equation}
The identity \(j_\alpha^2=I\) makes \(\theta\) an involution.
Separately, \eqref{eq:ch12-reflection-covariance-fibres} makes it intertwine
the Euclidean action with conjugation by \(\theta\).

\Dtopic{technical.41}{The physical local-field Hilbert space}
\begin{definition}[Borchers-Uhlmann algebra]
\label{def:ch12-borchers}
The Borchers-Uhlmann algebra over \(\mathscr E\) is the locally convex direct sum
\begin{equation}
 \mathfrak B(\mathscr E)
 =
 \bigoplus_{n=0}^{\infty}
 \mathscr E^{\widehat\otimes n},
 \qquad
 \mathscr E^{\widehat\otimes 0}=\mathbb C,
 \label{eq:ch12-borchers}
\end{equation}
where \(\widehat\otimes\) denotes the completed projective tensor product.  Multiplication is tensor concatenation.  The involution is defined on elementary tensors by
\begin{equation}
 (f_1\otimes\cdots\otimes f_n)^*
 =
 f_n^*\otimes\cdots\otimes f_1^*,
 \label{eq:ch12-borchers-star}
\end{equation}
where \(f^*\) denotes pointwise application of the fibre conjugation.  The anti-linear reflection \(\Theta\) is the anti-automorphism determined by
\begin{equation}
 \Theta(f_1\otimes\cdots\otimes f_n)
 =
 \theta f_n\otimes\cdots\otimes\theta f_1.
 \label{eq:ch12-borchers-theta}
\end{equation}
\end{definition}

This algebraic framework goes back to Borchers and is the natural carrier for families of vacuum expectation values \cite{Borchers1962,Wightman1956}.  The reversal of tensor order in \eqref{eq:ch12-borchers-theta} is essential: it makes \(\Theta\) compatible with the adjoint operation on the reconstructed field algebra.

Let
\begin{equation}
 \mathbb R^4_+
 =
 \{x\in\mathbb R^4:x_0>0\},
 \qquad
 \mathscr E_+
 =
 \{f\in\mathscr E:\operatorname{supp}f\subset\mathbb R^4_+\},
 \label{eq:ch12-positive-test-space}
\end{equation}
and let \(\mathfrak B_+\) be the unital subalgebra generated by \(\mathscr E_+\).  The strict half-space is used so that compactly supported positive-time observables remain in the positive-time algebra under sufficiently small negative translations and under arbitrary positive translations.

\begin{definition}[Schwinger functional]
\label{def:ch12-schwinger-functional}
A Schwinger functional is a continuous linear functional
\begin{equation}
 S:\mathfrak B(\mathscr E)\longrightarrow\mathbb C
 \label{eq:ch12-schwinger-functional}
\end{equation}
normalized by \(S(1)=1\).  Its \(n\)-point component \(S_n\) is the restriction of \(S\) to \(\mathscr E^{\widehat\otimes n}\).  The functional is bosonically symmetric when every \(S_n\) is invariant under permutations of its arguments.  It is Euclidean covariant under the proper Euclidean group \(E_+(4):=SO(4)\ltimes\mathbb R^4\) when
\begin{equation}
 S(\gamma F)=S(F)
 \qquad
 \bigl(\gamma\in E_+(4),\ F\in\mathfrak B(\mathscr E)\bigr),
 \label{eq:ch12-euclidean-covariance}
\end{equation}
where \(E_+(4)\) acts through the tensor extension of its action on \(\mathscr E\).  It is reflection positive when
\begin{equation}
 S\bigl((\Theta F)F\bigr)\ge0
 \qquad
 \bigl(F\in\mathfrak B_+\bigr).
 \label{eq:ch12-reflection-positivity}
\end{equation}
\end{definition}

The next lemma records the purely algebraic Hilbert-space consequence of \eqref{eq:ch12-reflection-positivity}.  No Markov property or sharp-time field is used.

\begin{lemma}[Osterwalder-Schrader Cauchy-Schwarz inequality]
\label{lem:ch12-os-cauchy-schwarz}
Suppose \(S\) is reflection positive.  Then
\begin{equation}
 q(F,G)
 =
 S\bigl((\Theta F)G\bigr),
 \qquad F,G\in\mathfrak B_+,
 \label{eq:ch12-os-form}
\end{equation}
defines a positive semidefinite Hermitian sesquilinear form.  Moreover,
\begin{equation}
 |q(F,G)|^2
 \le
 q(F,F)q(G,G)
 \label{eq:ch12-os-cauchy-schwarz}
\end{equation}
for all \(F,G\in\mathfrak B_+\).
\end{lemma}

\begin{proof}
The map \(q\) is anti-linear in its first argument and linear in its second argument because \(\Theta\) is anti-linear and \(S\) is linear.  Reflection positivity gives \(q(F,F)\ge0\).  A positive semidefinite complex sesquilinear form is Hermitian by the polarization identity.  Explicitly, for \(F,G\in\mathfrak B_+\), positivity of \(q(F+zG,F+zG)\) for \(z\in\{1,-1,i,-i\}\) yields
\begin{equation}
 q(F,G)
 =
 \frac14\sum_{k=0}^{3}(-i)^k q(F+i^kG,F+i^kG),
 \label{eq:ch12-polarization}
\end{equation}
which implies \(q(G,F)=\overline{q(F,G)}\).  If \(q(G,G)=0\), positivity of \(q(F+zG,F+zG)\) for arbitrary \(z\in\mathbb C\) forces \(q(F,G)=0\).  If \(q(G,G)>0\), choose \(z=-q(G,F)/q(G,G)\).  Then
\begin{equation}
 0
 \le
 q(F+zG,F+zG)
 =
 q(F,F)-\frac{|q(F,G)|^2}{q(G,G)},
 \label{eq:ch12-cs-completion-square}
\end{equation}
which is \eqref{eq:ch12-os-cauchy-schwarz}.
\end{proof}

\begin{definition}[Osterwalder-Schrader Hilbert space]
\label{def:ch12-os-hilbert}
The Osterwalder-Schrader null space is
\begin{equation}
 \mathcal N_S
 =
 \{F\in\mathfrak B_+:q(F,F)=0\}.
 \label{eq:ch12-os-null-space}
\end{equation}
The full extension defines the quotient completion \(\mathcal H_S=\overline{\mathfrak B_+/\mathcal N_S}\) in the norm induced by \(q\). The physical reconstruction uses the closure of the unit and test tensors whose factors lie in successively ordered, disjoint compact positive-time intervals. Their reflected pairings involve only coincidence-flat tests. This ordered-time completion is isometric to its image in \(\mathcal H_S\). Equality with the entire extension quotient requires ordered-core density there, and time evolution must agree on the common core.  The equivalence class of \(F\) is denoted \([F]\), and the vacuum vector is
\begin{equation}
 \Omega=[1].
 \label{eq:ch12-os-vacuum}
\end{equation}
\end{definition}

\begin{proposition}[Well-defined quotient and normalized vacuum]
\label{prop:ch12-os-quotient}
The null space \(\mathcal N_S\) is a linear subspace, the form \(q\) descends to a genuine inner product on \(\mathfrak B_+/\mathcal N_S\), and \(\|\Omega\|=1\).
\end{proposition}

\begin{proof}
If \(F\in\mathcal N_S\), Lemma~\ref{lem:ch12-os-cauchy-schwarz} gives \(q(F,G)=0\) for every \(G\in\mathfrak B_+\).  Hence, if \(F_1,F_2\in\mathcal N_S\) and \(a,b\in\mathbb C\), then
\begin{equation}
 q(aF_1+bF_2,aF_1+bF_2)=0,
 \label{eq:ch12-null-linearity}
\end{equation}
so \(\mathcal N_S\) is linear.  The same orthogonality shows that replacing a representative by an element of its null class does not change any inner product.  The quotient form is positive definite by construction.  Finally,
\begin{equation}
 \|\Omega\|^2
 =
 q(1,1)
 =
 S(1)
 =1.
 \label{eq:ch12-vacuum-normalization}
\end{equation}
\end{proof}

The preceding construction is elementary and unconditional.  Obtaining the full relativistic theory requires additional analytic conditions.  We impose the following sufficient Osterwalder-Schrader hypotheses on the observable fields.  The formulation is intentionally stronger than the weakest known reconstruction hypotheses; it is adapted to a finite family of renormalized gauge-invariant composite fields.

\begin{definition}[Reconstructible observable Schwinger family]
\label{def:ch12-reconstructible-family}
A Schwinger functional \(S\) is called reconstructible when it is bosonically symmetric, Euclidean covariant, and reflection positive, and when the following conditions hold.  Each component \(S_n\) is a tempered distribution on the appropriate tensor-product Schwartz space.  There exist a continuous Hilbertian seminorm \(p\) on \(\mathscr E\) and constants \(A,B\ge1\) such that
\begin{equation}
 |S_n(f_1,\ldots,f_n)|
 \le
 A B^n n!\prod_{j=1}^n p(f_j)
 \qquad
 \bigl(n\ge1\bigr).
 \label{eq:ch12-os-growth}
\end{equation}
Euclidean locality compatibility means that this bosonic permutation symmetry holds for the full extension to all Schwartz test functions, including its contact terms. This symmetry is the Euclidean input for local commutativity of the reconstructed Wightman fields \cite{r8,r9}; it does not assert strong commutation of their unbounded operator closures.  Finally, for all \(F,G\in\mathfrak B(\mathscr E)\) with bounded supports,
\begin{equation}
 \lim_{|a|\to\infty}
 S\bigl(F\,\tau_aG\bigr)
 =
 S(F)S(G),
 \label{eq:ch12-euclidean-cluster}
\end{equation}
whenever the translation vector \(a\) tends to infinity through a fixed Euclidean direction separating the supports.
\end{definition}

The preceding Euclidean conditions imply reconstruction of weakly local Wightman fields; they do not by themselves include the strong bounded-net property of Definition~\ref{def:strong-net-reconstruction}.

The factorial estimate \eqref{eq:ch12-os-growth} is a transparent sufficient regularity condition ensuring that the generating series is locally analytic in the test functions.  The corrected reconstruction theory and equivalent formulations are developed in \cite{r9,Glaser1974,Zinoviev1995,r10}.  The use of gauge-invariant observable fields avoids the need to place an indefinite gauge potential in the physical Hilbert space.

\begin{theorem}[Corrected Osterwalder-Schrader reconstruction]
\label{thm:ch12-os-reconstruction}
Let \(S\) be a reconstructible observable Schwinger functional in the sense of Definition~\ref{def:ch12-reconstructible-family}.  Then there exist a Hilbert space \(\mathcal H\), a unit vector \(\Omega\in\mathcal H\), a strongly continuous unitary representation \(U\) of the proper orthochronous Poincar\'e group, and operator-valued tempered distributions associated with the labels \(\alpha\in\mathcal I\), defined on a common invariant dense domain, such that the Wightman axioms hold.  The joint spectrum of the translation generators is contained in the closed forward light cone.  The vacuum \(\Omega\) is cyclic for the observable fields.  The reconstructed Wightman fields satisfy weak local commutativity on their common invariant domain; this conclusion alone does not assert strong commutation of their self-adjoint closures.  The Euclidean Green functions agree with the restrictions of \(S\) to Schwartz tests vanishing with all derivatives on the coincidence diagonals. The full extension of \(S\), including the contact terms, is part of the Euclidean input. Euclidean time translations act on the cyclic ordered-time Hilbert space by a strongly continuous self-adjoint contraction semigroup
\begin{equation}
 T(t)=e^{-tH},
 \qquad
 H\ge0,
 \qquad
 T(t)\Omega=\Omega,
 \label{eq:ch12-reconstructed-semigroup}
\end{equation}
where \(H\) is the Hamiltonian of the reconstructed Poincar\'e representation.
\end{theorem}

\begin{proof}
This is the corrected Osterwalder-Schrader reconstruction theorem in the observable tensor-field setting.  The original construction and its regularity correction are proved in \cite{r8,r9,Glaser1974}; semigroup formulations are given in \cite{Klein1978,KleinLandau1981}; standard detailed treatments appear in \cite{r10,r23}.  Definition~\ref{def:ch12-reconstructible-family} supplies temperedness, Euclidean covariance, bosonic symmetry, reflection positivity, the reconstruction-level growth bound, locality compatibility, and clustering.  On the coincidence-flat subspace these give the Euclidean axioms. A fixed Schwartz norm dominates the continuous seminorm on the finite sum of test spaces, so \eqref{eq:ch12-os-growth} implies the sufficient product-test bound of \cite[Section~IV.1]{r9}.  The finite family of tensor indices is handled by the finite-dimensional representations \(\rho_\alpha\) and the compatibility relation \eqref{eq:ch12-reflection-covariance-fibres}.  The cited theorem therefore yields all conclusions stated above.
\end{proof}

The associated bounded local von Neumann net is an
additional conclusion when
\Cref{def:strong-net-reconstruction} is verified.
The spectral gap is a property of the Hamiltonian on the entire physical vacuum complement.  It is therefore important to identify the vacuum projection before discussing decay in individual observable channels.

\newpage
\begin{lemma}[Large-time limit of a nonnegative semigroup]
\label{lem:ch12-semigroup-limit}
Let \(H\ge0\) be self-adjoint on a Hilbert space \(\mathcal H\), and let
\begin{equation}
 P_0=\mathbf 1_{\{0\}}(H)
 \label{eq:ch12-zero-projection}
\end{equation}
be the orthogonal projection onto \(\ker H\).  Then
\begin{equation}
 \operatorname*{s-lim}_{t\to\infty}e^{-tH}=P_0.
 \label{eq:ch12-semigroup-strong-limit}
\end{equation}
\end{lemma}

\begin{proof}
Let \(E_H\) be the spectral resolution of \(H\).  For \(u\in\mathcal H\),
\begin{equation}
 \|(e^{-tH}-P_0)u\|^2
 =
 \int_{(0,\infty)}e^{-2t\lambda}\,\mathrm d\mu_u(\lambda),
 \qquad
 \mu_u(B)=\|E_H(B)u\|^2.
 \label{eq:ch12-semigroup-limit-integral}
\end{equation}
The integrand converges pointwise to zero and is bounded by one.  Dominated convergence gives \eqref{eq:ch12-semigroup-strong-limit}.
\end{proof}

\begin{definition}[Physical vacuum]
\label{def:ch12-physical-vacuum}
A normalized invariant vector \(\Omega\in\ker H\) is called the physical vacuum.  It is unique when
\begin{equation}
 \ker H=\mathbb C\Omega.
 \label{eq:ch12-unique-vacuum}
\end{equation}
The corresponding rank-one projection is denoted
\begin{equation}
 P=|\Omega\rangle\langle\Omega|.
 \label{eq:ch12-vacuum-projection}
\end{equation}
\end{definition}

\begin{theorem}[Clustering and uniqueness of the vacuum]
\label{thm:ch12-clustering-vacuum}
Let \(H\ge0\) be self-adjoint, let \(\Omega\in\ker H\) be normalized, and let \(\mathcal D\subset\mathcal H\) be dense.  Suppose that
\begin{equation}
 \lim_{t\to\infty}
 \langle u,e^{-tH}v\rangle
 =
 \langle u,\Omega\rangle
 \langle\Omega,v\rangle
 \qquad
 \bigl(u,v\in\mathcal D\bigr).
 \label{eq:ch12-hilbert-cluster}
\end{equation}
Then \(\ker H=\mathbb C\Omega\).  Conversely, if \(\ker H=\mathbb C\Omega\), then \eqref{eq:ch12-hilbert-cluster} holds for all \(u,v\in\mathcal H\).
\end{theorem}

\begin{proof}
This is the classical clustering criterion \cite[Theorem~19.7.1]{r10}.
Lemma~\ref{lem:ch12-semigroup-limit} identifies the limiting matrix
elements with those of \(P_0=E_H(\{0\})\).
Equation~\eqref{eq:ch12-hilbert-cluster}, density, and boundedness
therefore give \(P_0=|\Omega\rangle\langle\Omega|\).
Conversely, this equality and the same strong semigroup limit give
\eqref{eq:ch12-hilbert-cluster} on all of \(\mathcal H\times\mathcal H\).
\end{proof}

\begin{corollary}[Euclidean cluster property implies vacuum uniqueness]
\label{cor:ch12-euclidean-cluster-vacuum}
Let \(S\) be reconstructible, and suppose the images in \(\mathcal H_S\) of bounded positive-time local observables are dense.  If the Euclidean cluster property implies
\begin{equation}
 \lim_{t\to\infty}
 \langle[F],e^{-tH}[G]\rangle
 =
 \langle[F],\Omega\rangle
 \langle\Omega,[G]\rangle
 \label{eq:ch12-os-cluster-matrix}
\end{equation}
for all such \(F,G\), then the reconstructed vacuum is unique.
\end{corollary}

\begin{proof}
Apply Theorem~\ref{thm:ch12-clustering-vacuum} to the dense set of local Osterwalder-Schrader vectors.
\end{proof}

The use of physical time in \eqref{eq:ch12-os-cluster-matrix} is essential.  Equal-time convergence alone neither determines the generator \(H\) nor controls its spectrum. 
\Dtopic{technical.42}{Spectral thresholds and Euclidean correlations}
\begin{definition}[Abstract spectral lower edge and physical mass gap]
\label{def:ch12-mass-gap}
Let \(H\ge0\) be self-adjoint and let \(P_0=E_H(\{0\})\).  The abstract spectral lower edge is
\begin{equation}
 m_{\mathrm{sp}}(H)
 =
 \inf\bigl(\operatorname{spec}(H)\setminus\{0\}\bigr),
 \label{eq:ch12-mass-gap-definition}
\end{equation}
with the convention that the infimum of the empty set is \(+\infty\).  For
\(m>0\), the inclusion
\begin{equation}
 \operatorname{spec}(H)
 \subset
 \{0\}\cup[m,\infty).
 \label{eq:ch12-spectral-gap}
\end{equation}
is an abstract spectral-separation statement.  It constitutes a physical mass
gap in the sense of Definition~\ref{def:physical-mass-gap} only when
\(P_0\neq I\), the zero-energy spectral projection has the vacuum multiplicity
required by the axiomatic formulation, and the positive spectrum is nonempty.
Under those conditions \(m(H)=m_{\mathrm{sp}}(H)<\infty\).  If \(P_0=I\), the
displayed inclusion is true for every \(m>0\) but is not a physical mass gap.
\end{definition}

\begin{theorem}[Spectral, form, semigroup, resolvent, and susceptibility equivalence]
\label{thm:semigroup-gap}
Let \(H\ge0\) be self-adjoint, let \(P\) be the projection onto \(\ker H\), and let \(m>0\).  The following assertions are equivalent.  The spectrum satisfies \eqref{eq:ch12-spectral-gap}.  The closed quadratic form
\begin{equation}
 \mathcal E(u)=\|H^{1/2}u\|^2,
 \qquad
 u\in\operatorname{Dom}(H^{1/2}),
 \label{eq:ch12-H-form}
\end{equation}
satisfies
\begin{equation}
 \mathcal E(u)
 \ge
 m\|(I-P)u\|^2.
 \label{eq:ch12-H-poincare}
\end{equation}
The physical-time semigroup satisfies
\begin{equation}
 \|e^{-tH}(I-P)\|
 \le
 e^{-mt}
 \qquad
 (t\ge0).
 \label{eq:ch12-semigroup-gap}
\end{equation}
For every \(\alpha>0\), the resolvent satisfies
\begin{equation}
 \|(H+\alpha)^{-1}(I-P)\|
 \le
 \frac1{m+\alpha}.
 \label{eq:ch12-resolvent-gap}
\end{equation}
Finally, for every \(u\in(I-P)\mathcal H\),
\begin{equation}
 \int_0^\infty
 \langle u,e^{-tH}u\rangle\,\mathrm dt
 \le
 \frac1m\|u\|^2.
 \label{eq:ch12-susceptibility-bound}
\end{equation}
\end{theorem}

\begin{proof}
Let \(E_H\) be the spectral resolution of \(H\).  If \eqref{eq:ch12-spectral-gap} holds, then for \(u\in\operatorname{Dom}(H^{1/2})\),
\begin{align}
 \mathcal E(u)
 &=
 \int_{[0,\infty)}\lambda\,\mathrm d\mu_u(\lambda)
 \notag\\
 &\ge
 m\int_{[m,\infty)}\mathrm d\mu_u(\lambda)
 =
 m\|(I-P)u\|^2,
 \label{eq:ch12-spectral-to-form}
\end{align}
which proves \eqref{eq:ch12-H-poincare}.  Conversely, suppose \eqref{eq:ch12-H-poincare} holds.  For \(0<r<m\) and \(u=E_H((0,r])v\), the inequality gives
\begin{equation}
 r\|u\|^2
 \ge
 \langle u,Hu\rangle
 \ge
 m\|u\|^2.
 \label{eq:ch12-form-excludes-spectrum}
\end{equation}
Hence \(u=0\), so \(E_H((0,r])=0\) for every \(r<m\), which is \eqref{eq:ch12-spectral-gap}.

Under \eqref{eq:ch12-spectral-gap}, functional calculus gives
\begin{equation}
 \|e^{-tH}(I-P)\|
 =
 \sup_{\lambda\in\operatorname{spec}(H)\setminus\{0\}}
 e^{-t\lambda}
 \le
 e^{-mt},
 \label{eq:ch12-spectral-to-semigroup}
\end{equation}
so \eqref{eq:ch12-semigroup-gap} follows.  Conversely, if \eqref{eq:ch12-semigroup-gap} holds and \(0<r<m\), then for \(u\in\operatorname{Ran}E_H((0,r])\),
\begin{equation}
 e^{-tr}\|u\|
 \le
 \|e^{-tH}u\|
 \le
 e^{-tm}\|u\|.
 \label{eq:ch12-semigroup-excludes-spectrum}
\end{equation}
Letting \(t\to\infty\) gives \(u=0\).  Thus \eqref{eq:ch12-spectral-gap} holds.

The resolvent equivalence follows similarly from
\begin{equation}
 \|(H+\alpha)^{-1}(I-P)\|
 =
 \sup_{\lambda\in\operatorname{spec}(H)\setminus\{0\}}
 \frac1{\lambda+\alpha}.
 \label{eq:ch12-resolvent-spectral-formula}
\end{equation}
If \eqref{eq:ch12-resolvent-gap} holds for every \(\alpha>0\), then no spectral point \(\lambda\in(0,m)\) can occur, because \((\lambda+\alpha)^{-1}>(m+\alpha)^{-1}\).

Finally, when \eqref{eq:ch12-spectral-gap} holds, Tonelli's theorem gives, for \(u\perp\ker H\),
\begin{align}
 \int_0^\infty\langle u,e^{-tH}u\rangle\,\mathrm dt
 &=
 \int_{[m,\infty)}
 \left(\int_0^\infty e^{-t\lambda}\,\mathrm dt\right)
 \mathrm d\mu_u(\lambda)
 \notag\\
 &=
 \int_{[m,\infty)}\frac1\lambda\,\mathrm d\mu_u(\lambda)
 \le
 \frac1m\|u\|^2.
 \label{eq:ch12-susceptibility-spectral}
\end{align}
Conversely, suppose \eqref{eq:ch12-susceptibility-bound} holds.  For \(0<r<m\) and \(u\in\operatorname{Ran}E_H((0,r])\), the left-hand side of \eqref{eq:ch12-susceptibility-bound} is at least \(r^{-1}\|u\|^2\).  Since \(r^{-1}>m^{-1}\), one obtains \(u=0\).  Hence \eqref{eq:ch12-spectral-gap} holds.
\end{proof}

\begin{proposition}[Dimensionless transfer gap and physical energy gap]
\label{prop:ch12-transfer-physical-gap}
Let \(a>0\), let \(H_a\) be a nonnegative self-adjoint operator on
\(\mathcal H_a\), and let \(P_a\equiv E_{H_a}(\{0\})\) project onto its full kernel.
Put \(T_a\equiv e^{-aH_a}\) and
\begin{equation}
 \lambda_a\equiv\|T_a(I-P_a)\|,
 \qquad \delta_a\equiv 1-\lambda_a.
 \label{eq:ch12-transfer-gap-definitions}
\end{equation}
If \((I-P_a)\mathcal H_a\ne\{0\}\), then
\begin{equation}
 m_a\equiv\inf\bigl(\operatorname{spec}(H_a)\setminus\{0\}\bigr)
 \in[0,\infty),
 \label{eq:ch12-cutoff-energy-gap}
\end{equation}
\(0<\lambda_a\le1\), \(0\le\delta_a<1\), and
\begin{equation}
 \lambda_a=e^{-am_a},\qquad
 \delta_a=1-e^{-am_a},\qquad
 m_a=-\frac1a\log(1-\delta_a).
 \label{eq:ch12-exact-gap-conversion}
\end{equation}
In particular,
\begin{equation}
 \frac{\delta_a}{a}\le m_a,
 \label{eq:ch12-gap-lower-conversion}
\end{equation}
and, whenever \(0\le\delta_a\le\delta_0<1\),
\begin{equation}
 m_a\le\frac{\delta_a}{a(1-\delta_0)}.
 \label{eq:ch12-gap-upper-conversion}
\end{equation}
A lower bound \(0<d\le\delta_a\) gives \(m_a\ge -a^{-1}\log(1-d)\).
For \(0<d\le D<1\), the exact two-sided comparison is
\begin{equation}
 d\le\delta_a\le D
 \quad\Longleftrightarrow\quad
 -\log(1-d)\le am_a\le-\log(1-D).
\end{equation}

For a family with nonzero vacuum complement at all sufficiently small
spacings, \(m_a=\Theta(a^{-1})\) as \(a\downarrow0\) if and only if
there are fixed \(0<d\le D<1\) such that \(d\le\delta_a\le D\) eventually.
For each finite \(m_*\ge0\),
\begin{equation}
 m_a\longrightarrow m_*
 \quad\Longleftrightarrow\quad
 \frac{\delta_a}{a}\longrightarrow m_*
 \quad\Longleftrightarrow\quad
 \delta_a=m_*a+o(a).
\end{equation}
The estimate \(\delta_a=\Theta(a)\) is equivalent to \(m_a=\Theta(1)\).
Neither estimate alone guarantees convergence.

If \(P_a=I\), then \(H_a=0\), \(\lambda_a=0\) and \(\delta_a=1\).
The positive spectrum is empty and its extended lower edge is \(+\infty\).
The real logarithmic formula applies only in the nonempty case.
\end{proposition}

\begin{proof}
Suppose first that \(I-P_a\ne0\). The spectral projection on
\((0,\infty)\) is \(I-P_a\), so the positive spectrum is nonempty.
For every \(\epsilon>0\) the open interval \((0,m_a+\epsilon)\) meets the
spectrum and hence has nonzero spectral projection. A unit vector in its
range gives a lower bound \(e^{-a(m_a+\epsilon)}\) for the centered
transfer norm. The spectral theorem also gives the upper bound \(e^{-am_a}\).
Letting \(\epsilon\downarrow0\), we obtain
\begin{equation}
 \|T_a(I-P_a)\|
 =\sup_{E\in\operatorname{spec}(H_a)\setminus\{0\}}e^{-aE}
 =e^{-am_a}.
 \label{eq:ch12-transfer-norm-functional-calculus}
\end{equation}
This proves \eqref{eq:ch12-exact-gap-conversion} even when \(m_a=0\)
or the lower edge is unattained. For \(0\le x<1\),
\begin{equation}
 x\le-\log(1-x)=\int_0^x\frac{\mathrm ds}{1-s}\le\frac{x}{1-x}.
 \label{eq:ch12-log-lower}
\end{equation}
If also \(x\le\delta_0<1\), then
\begin{equation}
 -\log(1-x)\le\frac{x}{1-\delta_0}.
 \label{eq:ch12-log-upper}
\end{equation}
Substitution of \(x=\delta_a\) gives \eqref{eq:ch12-gap-lower-conversion}
and \eqref{eq:ch12-gap-upper-conversion}. Monotonicity of
\(-\log(1-x)\) gives the one-sided and two-sided comparisons.
Conversely, constants \(0<c\le am_a\le C<\infty\) give
\(d=1-e^{-c}\) and \(D=1-e^{-C}\).
The upper bound \(D<1\) is essential. On \(\mathbb C^2\), the operator
\(\operatorname{diag}(0,a^{-2})\) has
\(\delta_a=1-e^{-1/a}\ge1-e^{-1}\) for \(0<a\le1\), yet \(am_a\to\infty\).

Integration of \(e^{-s}\) from \(0\) to \(am_a\) yields
\(m_a e^{-am_a}\le\delta_a/a\le m_a\). Thus a finite limit of \(m_a\)
is also the limit of \(\delta_a/a\). Conversely, boundedness of \(\delta_a/a\)
implies \(\delta_a\to0\), and
\begin{equation}
 \frac{\delta_a}{a}\le m_a\le\frac{\delta_a/a}{1-\delta_a}.
\end{equation}
This gives the converse and the first-order expansion. The same two
estimates give the equivalence of the two orders. For \(a_n=1/(n+1)\)
take diagonal energies \(0,1\) at even \(n\) and \(0,2\) at odd \(n\).
The bounds hold while the second energy has no limit.
Finally \(P_a=I\) concentrates the spectral measure at zero, giving
\(H_a=0\) and \(T_a=I\).
\end{proof}

\begin{corollary}[Time-normalized transfer form]
\label{cor:ch12-time-normalized-transfer-form}
Under the hypotheses of Proposition~\ref{prop:ch12-transfer-physical-gap}, define
\begin{equation}
 \mathfrak t_a(u)
 =
 \frac1a\langle u,(I-T_a)u\rangle.
 \label{eq:ch12-time-normalized-form}
\end{equation}
If \((I-P_a)\mathcal H_a\ne\{0\}\), the optimal coercivity constant
on the vacuum complement is
\begin{equation}
 \mathfrak m_a
 =
 \frac{1-e^{-am_a}}{a}.
 \label{eq:ch12-time-normalized-gap}
\end{equation}
In this case, if \(m_a\ge m_*>0\) and \(a\le \bar a\), then
\begin{equation}
 \mathfrak m_a
 \ge
 \frac{1-e^{-\bar a m_*}}{\bar a}.
 \label{eq:ch12-time-normalized-uniform}
\end{equation}
Conversely, if \(\mathfrak m_a\ge c_*>0\) and \(ac_*<1\), then
\begin{equation}
 m_a
 \ge
 -\frac1a\log(1-ac_*).
 \label{eq:ch12-form-to-energy-gap}
\end{equation}
If \(P_a=I\), every real lower bound holds on the vacuum complement
and the extended infimum of its Rayleigh quotients is \(+\infty\).
\end{corollary}

\begin{proof}
For \(I-P_a\ne0\), a unit vector \(u\) in the vacuum complement satisfies
\begin{equation}
 \mathfrak t_a(u)
 =\int_{(0,\infty)}\frac{1-e^{-aE}}a\,\mathrm d\mu_u(E)
 \ge\frac{1-e^{-am_a}}a.
\end{equation}
On the nonzero range of \(E_{H_a}((0,m_a+\epsilon))\), the unit-vector
values are at most \((1-e^{-a(m_a+\epsilon)})/a\).
Letting \(\epsilon\downarrow0\) proves \eqref{eq:ch12-time-normalized-gap}.
For \(m_a\ge m_*>0\) and \(a\le\bar a\),
\begin{equation}
 \mathfrak m_a\ge\int_0^{m_*}e^{-as}\,\mathrm ds
 \ge\int_0^{m_*}e^{-\bar a s}\,\mathrm ds
 =\frac{1-e^{-\bar a m_*}}{\bar a}.
\end{equation}
The reverse implication follows by taking logarithms in
\(e^{-am_a}\le1-ac_*\). If \(P_a=I\), the complement contains no unit vector.
\end{proof}

\begin{corollary}[Mixed matrix-coefficient decay]
\label{cor:ch12-mixed-decay}
Under the equivalent conditions of Theorem~\ref{thm:semigroup-gap},
\begin{equation}
 \left|
 \langle u,e^{-tH}v\rangle
 -
 \langle u,Pv\rangle
 \right|
 \le
 e^{-mt}
 \|(I-P)u\|\,\|(I-P)v\|
 \label{eq:ch12-mixed-decay}
\end{equation}
for all \(u,v\in\mathcal H\) and \(t\ge0\).
\end{corollary}

\begin{proof}
The projection \(P\) commutes with \(H\), and \(e^{-tH}P=P\).  Hence
\begin{equation}
 \langle u,e^{-tH}v\rangle-\langle u,Pv\rangle
 =
 \langle (I-P)u,e^{-tH}(I-P)v\rangle.
 \label{eq:ch12-centered-semigroup}
\end{equation}
Cauchy-Schwarz and \eqref{eq:ch12-semigroup-gap} give \eqref{eq:ch12-mixed-decay}.
\end{proof}

\begin{lemma}[Spectral representation of a Euclidean two-point function]
\label{lem:ch12-laplace-spectral}
For \(u\in\mathcal H\), define
\begin{equation}
 C_u(t)=\langle u,e^{-tH}u\rangle,
 \qquad t\ge0.
 \label{eq:ch12-two-point-function}
\end{equation}
Then there is a unique finite positive measure \(\mu_u\) on \([0,\infty)\) such that
\begin{equation}
 C_u(t)
 =
 \int_{[0,\infty)}e^{-t\lambda}\,\mathrm d\mu_u(\lambda).
 \label{eq:ch12-laplace-representation}
\end{equation}
For every integer \(k\ge0\), the function \(C_u\) is \(C^\infty\) on \((0,\infty)\) and
\begin{equation}
 (-1)^k C_u^{(k)}(t)
 =
 \int_{[0,\infty)}\lambda^k e^{-t\lambda}\,\mathrm d\mu_u(\lambda)
 \ge0.
 \label{eq:ch12-complete-monotonicity}
\end{equation}
\end{lemma}

\begin{proof}
Take \(\mu_u(B)=\langle u,E_H(B)u\rangle\).  Equation~\eqref{eq:ch12-laplace-representation} is the spectral theorem.  For fixed \(t>0\), the function \(\lambda\mapsto\lambda^ke^{-t\lambda}\) is bounded on \([0,\infty)\).  Differentiation under the integral is therefore justified by dominated convergence on compact subintervals of \((0,\infty)\), yielding \eqref{eq:ch12-complete-monotonicity}.
\end{proof}

\begin{lemma}[Exponential decay determines the spectral threshold]
\label{lem:ch12-decay-support}
Let \(u\perp\ker H\), and let \(m>0\).  The spectral measure \(\mu_u\) is supported in \([m,\infty)\) if and only if there exists \(C_u<\infty\) such that
\begin{equation}
 C_u(t)
 \le
 C_u e^{-mt}
 \qquad
 (t\ge0).
 \label{eq:ch12-vector-decay}
\end{equation}
If the support condition holds, one may take \(C_u=\|u\|^2\).
\end{lemma}

\begin{proof}
If \(\operatorname{supp}\mu_u\subset[m,\infty)\), then \eqref{eq:ch12-laplace-representation} gives
\begin{equation}
 C_u(t)
 \le
 e^{-mt}\mu_u([m,\infty))
 =
 e^{-mt}\|u\|^2.
 \label{eq:ch12-support-implies-decay}
\end{equation}
Conversely, assume \eqref{eq:ch12-vector-decay}.  Fix \(\varepsilon\in(0,m)\).  If
\(a=\mu_u([0,m-\varepsilon])>0\), then
\begin{equation}
 C_u(t)
 \ge
 a e^{-(m-\varepsilon)t}.
 \label{eq:ch12-low-spectrum-lower}
\end{equation}
Combining this with \eqref{eq:ch12-vector-decay} gives \(a e^{\varepsilon t}\le C_u\) for all \(t\), a contradiction.  Thus \(\mu_u([0,m-\varepsilon])=0\).  Letting \(\varepsilon\downarrow0\) and using \(u\perp\ker H\) proves the support condition.
\end{proof}

\begin{theorem}[Dense-channel decay criterion for the full gap]
\label{thm:ch12-dense-decay-gap}
\begingroup{}
Let \(P_0=E_H(\{0\})\) and let
\(\mathcal D\subset(I-P_0)\mathcal H\) be norm dense.  Suppose that for some
\(m>0\) and every \(u\in\mathcal D\) there exists \(C_u<\infty\) such that
\eqref{eq:ch12-vector-decay} holds.
\endgroup{}  Then
\begin{equation}
 \operatorname{spec}(H)
 \subset
 \{0\}\cup[m,\infty).
 \label{eq:ch12-dense-decay-full-gap}
\end{equation}
\end{theorem}

\begin{proof}
By Lemma~\ref{lem:ch12-decay-support},
\begin{equation}
 E_H((0,m))u=0
 \qquad
 (u\in\mathcal D).
 \label{eq:ch12-projection-zero-dense}
\end{equation}
\begingroup{}
The spectral projection \(E_H((0,m))\) is bounded.  Since \(\mathcal D\) is
dense in \((I-P_0)\mathcal H\), it vanishes on the full zero-energy
complement.  It also vanishes on \(P_0\mathcal H\) by definition.  Hence
\(E_H((0,m))=0\), proving \eqref{eq:ch12-dense-decay-full-gap}.
\endgroup{}
\end{proof}

The continuum estimate of \Cref{thm:ch10-cluster-limit} supplies common-rate decay on the bounded observable core once the evaluation, reflection, translation, and Osterwalder-Schrader semigroup identities are established. The direct gap implication in \Cref{prop:ch12-clustering-route-gap} additionally requires density of the centered quotient images in the full vacuum complement.

\begin{corollary}[Analytic reduced resolvent of a centered Euclidean correlator]
\label{cor:ch12-correlator-resolvent}
Assume the gap is at least \(m>0\), and let \(u\perp\ker H\).  The Laplace transform
\begin{equation}
 \widehat C_u(z)
 =
 \int_0^\infty e^{-zt}C_u(t)\,\mathrm dt
 \label{eq:ch12-correlator-laplace-transform}
\end{equation}
is analytic in the half-plane \(\operatorname{Re}z>-m\) and satisfies
\begin{equation}
 \widehat C_u(z)
 =
 \langle u,R_\perp(z)u\rangle,
 \qquad
 |\widehat C_u(z)|
 \le
 \frac{\|u\|^2}{m+\operatorname{Re}z}.
 \label{eq:ch12-correlator-resolvent-bound}
\end{equation}
\end{corollary}

\begin{proof}
Define the reduced resolvent by
\begin{equation}
 R_\perp(z)
 =
 \int_{[m,\infty)}\frac{1}{\lambda+z}\,\mathrm dE_H(\lambda),
 \qquad
 \operatorname{Re}z>-m.
 \label{eq:ch12-reduced-resolvent}
\end{equation}
The gap estimate gives \(|C_u(t)|\le e^{-mt}\|u\|^2\), so \eqref{eq:ch12-correlator-laplace-transform} converges normally on compact subsets of \(\operatorname{Re}z>-m\).  Analyticity follows.  Fubini's theorem and the spectral representation give
\begin{align}
 \widehat C_u(z)
 &=
 \int_{[m,\infty)}
 \left(\int_0^\infty e^{-t(z+\lambda)}\,\mathrm dt\right)
 \mathrm d\mu_u(\lambda)
 \notag\\
 &=
 \int_{[m,\infty)}\frac1{\lambda+z}\,\mathrm d\mu_u(\lambda)
 =
 \langle u,R_\perp(z)u\rangle.
 \label{eq:ch12-correlator-resolvent-proof}
\end{align}
Since \(|\lambda+z|\ge \lambda+\operatorname{Re}z\ge m+\operatorname{Re}z\), the stated bound follows.
\end{proof} 
The cutoff Hilbert spaces need not be naturally embedded in the continuum Hilbert space.  The correct comparison is formulated through a common dense observable core, as in the convergence theory of spectral structures developed by Mosco and by Kuwae and Shioya \cite{r20,r21}.

\Dtopic{technical.43}{Convergence relative to the vacuum}
\begin{definition}[Hilbert comparison system]
\label{def:ch12-comparison-system}
A Hilbert comparison system consists of Hilbert spaces \(\mathcal H_n\) and \(\mathcal H\), a complex vector space \(\mathscr C\), and linear maps
\begin{equation}
 \Phi_n:\mathscr C\to\mathcal H_n,
 \qquad
 \Phi:\mathscr C\to\mathcal H,
 \label{eq:ch12-comparison-maps}
\end{equation}
such that \(\Phi_n(\mathscr C)\) is dense in \(\mathcal H_n\) for every \(n\), \(\Phi(\mathscr C)\) is dense in \(\mathcal H\), and
\begin{equation}
 \langle\Phi_nF,\Phi_nG\rangle_{\mathcal H_n}
 \longrightarrow
 \langle\Phi F,\Phi G\rangle_{\mathcal H}
 \qquad
 (F,G\in\mathscr C).
 \label{eq:ch12-comparison-inner-products}
\end{equation}
A sequence \(u_n\in\mathcal H_n\) converges weakly to \(u\in\mathcal H\) when
\begin{equation}
 \sup_n\|u_n\|_{\mathcal H_n}<\infty
 \quad\text{and}\quad
 \langle u_n,\Phi_nF\rangle_{\mathcal H_n}
 \longrightarrow
 \langle u,\Phi F\rangle_{\mathcal H}
 \quad(F\in\mathscr C).
 \label{eq:ch12-varying-weak}
\end{equation}
It converges strongly to \(u\) if there are \(F_j\in\mathscr C\) with \(\Phi F_j\to u\) and
\begin{equation}
 \lim_{j\to\infty}
 \limsup_{n\to\infty}
 \|u_n-\Phi_nF_j\|_{\mathcal H_n}=0.
 \label{eq:ch12-varying-strong}
\end{equation}
\end{definition}

\begin{definition}[Generalized Mosco convergence]
\label{def:ch12-mosco}
Let \(\mathcal E_n\) and \(\mathcal E\) be densely defined closed nonnegative quadratic forms on \(\mathcal H_n\) and \(\mathcal H\).  The forms \(\mathcal E_n\) converge to \(\mathcal E\) in the generalized Mosco sense when the following two conditions hold.  Whenever \(u_n\) converges weakly to \(u\),
\begin{equation}
 \mathcal E(u)
 \le
 \liminf_{n\to\infty}\mathcal E_n(u_n).
 \label{eq:ch12-mosco-liminf}
\end{equation}
For every \(u\in\mathcal H\), there is a strongly convergent sequence \(u_n\to u\) such that
\begin{equation}
 \mathcal E(u)
 \ge
 \limsup_{n\to\infty}\mathcal E_n(u_n).
 \label{eq:ch12-mosco-recovery}
\end{equation}
The value of a form outside its domain is understood to be \(+\infty\).
\end{definition}

\begin{definition}[Vacuum-compatible comparison]
\label{def:ch12-vacuum-compatible}
A comparison system is vacuum compatible when there is \(\mathbf1\in\mathscr C\) such that
\begin{equation}
 \Omega_n=\Phi_n\mathbf1,
 \qquad
 \Omega=\Phi\mathbf1,
 \qquad
 \|\Omega_n\|=\|\Omega\|=1,
 \label{eq:ch12-vacuum-core}
\end{equation}
and \(\Omega_n\to\Omega\) strongly.  The corresponding rank-one projections are
\begin{equation}
 P_n=|\Omega_n\rangle\langle\Omega_n|,
 \qquad
 P=|\Omega\rangle\langle\Omega|.
 \label{eq:ch12-vacuum-projections}
\end{equation}
\end{definition}

\begin{lemma}[Inner products of strongly convergent sequences]
\label{lem:ch12-strong-inner-products}
If \(u_n\to u\) and \(v_n\to v\) strongly in a Hilbert comparison system, then
\begin{equation}
 \langle u_n,v_n\rangle_{\mathcal H_n}
 \longrightarrow
 \langle u,v\rangle_{\mathcal H}.
 \label{eq:ch12-strong-inner-products}
\end{equation}
\end{lemma}

\begin{proof}
Choose core approximants \(F_j,G_j\in\mathscr C\) for the two strongly convergent sequences as in \eqref{eq:ch12-varying-strong}.  The norms of \(u_n\) and \(v_n\) are bounded, because they are uniformly approximated by core sequences whose norms converge by \eqref{eq:ch12-comparison-inner-products}.  For fixed \(j\), insert \(\Phi_nF_j\) and \(\Phi_nG_j\) into the inner product.  Cauchy-Schwarz gives
\begin{align}
 &\left|
 \langle u_n,v_n\rangle
 -
 \langle\Phi_nF_j,\Phi_nG_j\rangle
 \right|
 \notag\\
 &\qquad\le
 \|u_n-\Phi_nF_j\|\,\|v_n\|
 +
 \|\Phi_nF_j\|\,\|v_n-\Phi_nG_j\|.
 \label{eq:ch12-strong-inner-product-error}
\end{align}
Taking \(n\to\infty\), using \eqref{eq:ch12-comparison-inner-products}, and then taking \(j\to\infty\) proves \eqref{eq:ch12-strong-inner-products}.
\end{proof}

\begin{lemma}[Convergence of vacuum components]
\label{lem:ch12-vacuum-components}
In a vacuum-compatible comparison system, if \(u_n\to u\) strongly, then
\begin{equation}
 \langle\Omega_n,u_n\rangle_{\mathcal H_n}
 \longrightarrow
 \langle\Omega,u\rangle_{\mathcal H}
 \label{eq:ch12-vacuum-coefficients}
\end{equation}
and
\begin{equation}
 (I-P_n)u_n
 \longrightarrow
 (I-P)u
 \quad\text{strongly}.
 \label{eq:ch12-centered-strong-convergence}
\end{equation}
\end{lemma}

\begin{proof}
Lemma~\ref{lem:ch12-strong-inner-products}, applied to \(\Omega_n\to\Omega\) and \(u_n\to u\), gives \eqref{eq:ch12-vacuum-coefficients}.  Therefore
\begin{equation}
 P_nu_n
 =
 \langle\Omega_n,u_n\rangle\Omega_n
 \longrightarrow
 \langle\Omega,u\rangle\Omega
 =Pu
 \label{eq:ch12-projected-strong}
\end{equation}
strongly.  Subtracting from \(u_n\to u\) proves \eqref{eq:ch12-centered-strong-convergence}.
\end{proof}

\begin{theorem}[Stability of a physical Poincar\'e inequality]
\label{thm:continuum-poincare}
Let \((\mathcal H_n,\mathcal H,\mathscr C,\Phi_n,\Phi)\) be vacuum compatible.  Let \(\mathcal E_n\) Mosco-converge to \(\mathcal E\), and assume
\begin{equation}
 \mathcal E_n(\Omega_n)=0,
 \qquad
 \mathcal E(\Omega)=0.
 \label{eq:ch12-zero-vacuum-energies}
\end{equation}  Suppose that there is \(m_*>0\) such that
\begin{equation}
 \mathcal E_n(u)
 \ge
 m_*\|(I-P_n)u\|_{\mathcal H_n}^2
 \qquad
 \bigl(u\in\operatorname{Dom}(\mathcal E_n)\bigr)
 \label{eq:ch12-cutoff-poincare}
\end{equation}
for every \(n\).  Then
\begin{equation}
 \mathcal E(u)
 \ge
 m_*\|(I-P)u\|_{\mathcal H}^2
 \qquad
 \bigl(u\in\operatorname{Dom}(\mathcal E)\bigr).
 \label{eq:ch12-continuum-poincare}
\end{equation}
\end{theorem}

\begin{proof}
Fix \(u\in\operatorname{Dom}(\mathcal E)\).  By the Mosco recovery condition, there are \(u_n\to u\) strongly such that
\begin{equation}
 \limsup_{n\to\infty}\mathcal E_n(u_n)
 \le
 \mathcal E(u).
 \label{eq:ch12-recovery-energy}
\end{equation}
The cutoff inequality \eqref{eq:ch12-cutoff-poincare} and Lemma~\ref{lem:ch12-vacuum-components} give
\begin{align}
 \mathcal E(u)
 &\ge
 \limsup_{n\to\infty}\mathcal E_n(u_n)
 \notag\\
 &\ge
 m_*
 \lim_{n\to\infty}
 \|(I-P_n)u_n\|^2
 =
 m_*\|(I-P)u\|^2.
 \label{eq:ch12-poincare-passage}
\end{align}
This is \eqref{eq:ch12-continuum-poincare}.
\end{proof}

\begin{corollary}[No low-energy spectral pollution]
\label{cor:ch12-no-pollution}
Let \(H\) be the nonnegative self-adjoint operator associated with \(\mathcal E\).  Under the hypotheses of Theorem~\ref{thm:continuum-poincare},
\begin{equation}
 \ker H=\operatorname{Ran}P,
 \qquad
 \operatorname{spec}(H)
 \subset
 \{0\}\cup[m_*,\infty).
 \label{eq:ch12-limit-gap}
\end{equation}
In particular,
\begin{equation}
 \mathbf1_{(0,r)}(H)=0
 \qquad
 (0<r<m_*).
 \label{eq:ch12-no-pollution-projection}
\end{equation}
\end{corollary}

\begin{proof}
Equation~\eqref{eq:ch12-continuum-poincare} and Theorem~\ref{thm:semigroup-gap} imply the spectral inclusion in \eqref{eq:ch12-limit-gap}, provided \(P\) projects onto the zero-energy space.  Since \(\mathcal E(\Omega)=0\), \(\operatorname{Ran}P\subset\ker H\).  Conversely, if \(u\in\ker H\), then \(\mathcal E(u)=0\), so \eqref{eq:ch12-continuum-poincare} gives \((I-P)u=0\).  Thus \(\ker H=\operatorname{Ran}P\).  Equation~\eqref{eq:ch12-no-pollution-projection} is an equivalent spectral-projection formulation.
\end{proof}

The preceding argument uses the recovery part of Mosco convergence, not merely strong resolvent convergence stated without control of the vacuum vectors.  It is therefore insensitive to whether the continuum spectrum above the gap is discrete or continuous.

\begin{theorem}[Physical-time matrix elements determine the limiting form]
\label{thm:ch12-physical-time-mosco}
Let \(q_n\) and \(q\) be positive semidefinite Osterwalder-Schrader forms on a common positive-time algebra \(\mathscr C\), and let \(\mathcal H_n,\mathcal H\) be the corresponding quotient completions.  Let \(S_n(t)=e^{-tH_n}\) and \(S(t)=e^{-tH}\) be self-adjoint contraction semigroups.  Suppose that
\begin{equation}
 q_n(F,G)\longrightarrow q(F,G)
 \label{eq:ch12-os-form-convergence}
\end{equation}
and
\begin{equation}
 \langle[F]_n,S_n(t)[G]_n\rangle_{\mathcal H_n}
 \longrightarrow
 \langle[F],S(t)[G]\rangle_{\mathcal H}
 \label{eq:ch12-physical-time-convergence}
\end{equation}
for every \(F,G\in\mathscr C\) and every fixed \(t\ge0\).  Then the comparison maps \(\Phi_nF=[F]_n\) and \(\Phi F=[F]\) define a Hilbert comparison system, \(S_n(t)\) converges strongly to \(S(t)\) on strongly convergent vectors for every \(t>0\), and the forms of \(H_n\) converge to the form of \(H\) in the generalized Mosco sense.
\end{theorem}

\begin{proof}
Equation~\eqref{eq:ch12-os-form-convergence} is exactly the inner-product convergence required in Definition~\ref{def:ch12-comparison-system}.  Fix \(G\in\mathscr C\) and \(t>0\).  Equation~\eqref{eq:ch12-physical-time-convergence} shows that \(S_n(t)[G]_n\) converges weakly to \(S(t)[G]\) against the dense core.  Self-adjointness and the semigroup law give
\begin{align}
 \|S_n(t)[G]_n\|^2
 &=
 \langle[G]_n,S_n(2t)[G]_n\rangle
 \notag\\
 &\longrightarrow
 \langle[G],S(2t)[G]\rangle
 =
 \|S(t)[G]\|^2.
 \label{eq:ch12-semigroup-core-norm}
\end{align}
Weak convergence together with convergence of norms implies strong convergence on the core.  Contractivity extends the conclusion to every strongly convergent sequence by a standard three-term approximation argument.  The equivalence between strong convergence of self-adjoint contraction semigroups and generalized Mosco convergence of their closed nonnegative forms is the varying-Hilbert-space theorem of Kuwae and Shioya \cite{r21}, extending Mosco's variational convergence \cite{r20}.  Its hypotheses have just been verified, so the forms Mosco-converge.
\end{proof} 
We now isolate the exact model-dependent input required to apply the preceding abstract results.  The hypotheses are stated at the level of gauge-invariant observable Schwinger functions and physical-time Hamiltonian forms.  They do not introduce a gauge-fixed indefinite state space into the physical reconstruction.

\Dtopic{technical.44}{Identification of the local Hamiltonian}
\begin{hypothesis}[Continuum Osterwalder-Schrader package]
\label{hyp:ch12-OS-package}
Let \(S_{\mathrm{loc}}\) be a local gauge-invariant Schwinger distribution family, initially defined on the noncoincident spaces \(\mathcal S_n^\circ\) of Hypothesis~\ref{hyp:ch10-YM-package}, together with a specified extension to all Schwartz test functions. This extension defines a normalized continuous functional on the observable Borchers-Uhlmann algebra and satisfies every condition of Definition~\ref{def:ch12-reconstructible-family}; separated-point data alone do not supply that definition's full-Schwartz regularity, reflection positivity, or locality compatibility. The finite label family \(\mathcal I\) is a fixed local-field subfamily after canonical complexification, not a subfamily identified with the regularized random coordinates merely by notation. The cutoff local distributions use the same selected stationary states, spatial subsequences, continuum subsequence, and physical-time normalization as the selected family in Appendix~\ref{ch:continuum}. Write \(S_{\mathrm{YM}}\) for the specified extension \(S_{\mathrm{loc}}\), and use its prescribed conjugations and local reflection \(\Theta_{\mathrm{loc}}=\Theta_{\mathrm{BU}}\). On the full finite polynomial Borchers-Uhlmann algebra require
\begingroup{}
\begin{align}
 S_{\mathrm{YM}}(A)
 &=S_{\mathrm{loc}}(A),
 \label{eq:ch12-section11-moment-identification}\\
 S_{\mathrm{YM}}(\Theta_{\mathrm{BU}}A)
 &=S_{\mathrm{loc}}(\Theta_{\mathrm{loc}}A).
 \label{eq:ch12-section11-reflection-identification}
\end{align}
\endgroup{}
These identities identify the local distributional construction with its reconstruction functional; they do not identify an unflowed field polynomial with a random variable under the regularized probability law. The full-Schwartz extension and its contact terms must satisfy the prescribed symmetry, covariance, reflection, Ward, Bianchi, mixing, and derivative identities, independently of the moment hypotheses for \(\mathcal J_{\mathrm{reg}}\).  The functional is the cutoff limit of renormalized local gauge-invariant Wilson observables on \(\mathbb R^4\), is nontrivial in the Osterwalder-Schrader Hilbert-space sense, and satisfies the operator-product, stress-energy, ultraviolet normalization, and regulator-removal conditions that identify its local observable fields with pure Yang-Mills theory for the chosen compact simple gauge group.  For the combined application with Hypothesis~\ref{hyp:ch11-YM-OS-convergence}, require a unitary \(W_{\mathrm{loc}}:\mathcal H_{\mathrm b}\to\mathcal H_{\mathrm{loc}}\) from its full limiting bounded-algebra completion onto the full local-field reconstruction, with \(W_{\mathrm{loc}}\Omega_{\mathrm b}=\Omega_{\mathrm{loc}}\) and
\begin{equation}
 W_{\mathrm{loc}}e^{-tH_{\mathrm b}}
 =e^{-tH_{\mathrm{loc}}}W_{\mathrm{loc}}
 \qquad(t\geq0).
\end{equation}
Its source and target refer to the same selected stationary state family, continuum subsequence, and physical-time translations. The ordered local test vectors must generate the intended cyclic physical sector. If the full polynomial quotient of the Euclidean extension is used in this identification, require density of the ordered core in that quotient and agreement of the semigroups there, or supply an independent identification with the physical cyclic completion. Additional field labels must be included if needed for generation. The unitary and its intertwining property are separate matching data, not consequences of bounded-cylinder moments, tightness, or a fixed positive regularization scale. The semigroup identity implies equality of the transported generators and their domains before any mass-gap argument is used. The unitary is used in comparing generators across cutoffs.

\par\smallskip\noindent\emph{Stationary torus realization.}
For this application use the following sufficient matching
conditions. The reconstructed Ward or BRST equations, equality of
the comparison limits, and the two nontriviality conclusions below
are to be deduced from these data. Keep the other structural and
identification inputs, including the specified local extension.
Write $a_N=A/L^N$, $A>0$, $L>1$, and $g_N=u_{0,N}$ in the scheme of
Hypothesis~\ref{hyp:ch10-YM-package}. Use the same reference scale, trace
convention, curvature-square normalization of the action insertion,
and physical units throughout. Fix a plaquette conversion
$B$ strictly decreasing on $(0,r]$ and positive at the $g_N\in(0,r]$,
and strictly increasing steps $\sigma_N$ on that interval in the
ultraviolet direction. Require, uniformly in $N$,
\begin{equation}
 g_{N+1}=\sigma_N(g_N),\qquad
 \big|\sigma_N(v)-(v-\beta_0v^3+b_1^{\mathrm{uv}}v^5)\big|\le C v^7,
 \qquad 0<v\le r.
\end{equation}
Here $\beta_0=b_0(G)\log L$ and
$\beta_1^{\mathrm{cg}}=3\beta_0^2-b_1^{\mathrm{uv}}$.
The cross-horizon step is an additional compatibility assumption.
For each $N$ and real $t$ near zero supply continuous complex
multilinear joint forms, normalized to one in degree zero, whose
readings at $t=0$ give $S_{\mathrm{YM}}$. Require their admissible
joint probe to have the same raw reading as the local probe on
$L_{N,t}$ of Hypothesis~\ref{hyp:ch10-YM-package}. Use the real
conversion $x\mapsto\operatorname{Re}\phi(x)$. A joint box probe
uses an integrable invariant observable under a probability law in
positive volume. Joint test probes use a nonempty collection of
compactly supported tests of positive arity, with the same centre
$x_N$ and radius $R A/L^N$ for every spacetime argument.

Take a selected diagonal sequence of tori of depths $N_i\to\infty$
and spatial sides $n_i\ge2$ with $a_{N_i}n_i\to\infty$. Its identification
with the stipulated thermodynamic and continuum limits is required.
For the Wilson slab at coefficient $B(g_{N_i})$, let $T_i$ be the
normalized transfer operator and $Q_i$ the two-sided stationary law of
its ground-state transition. Require a unitary $J_i$ onto the
gauge-invariant slice sector which carries the cutoff vacuum to that
same normalized ground state, with
\begin{equation}
 \ker H_i=\mathbb C\Omega_i,\qquad
 J_i e^{-a_{N_i}H_i}=T_iJ_i .
\end{equation}
For the bounded cylinder comparison take $\Omega_i=[\mathbf 1]_i$
and impose the common decay rate on the dense cores at these indices.
In the form recovery argument keep the rate on every admissible
cutoff and use the selected indices for recovery.
The renormalized insertions $F_i(f)$ are invariant under residual
time-independent lattice gauge transformations. Their products are
integrable under $Q_i$. On product tests the extended cutoff readings are
\begin{equation}
 S_i(f_1\otimes\cdots\otimes f_k)
   =\int\prod_{j=1}^k F_i(f_j)\,\mathrm dQ_i
      +C_i(f_1,\ldots,f_k),
\end{equation}
with $C_i=0$ for pairwise disjoint supports. Assume convergence on
all joint Schwartz tests to the specified Schwinger family.

For each tuple of mixed labels $\alpha$, fix a continuous real-linear
map $E_\alpha$ from scalar joint tests to the joint test space of
these fields. On real product tests it applies the prescribed field
insertions in each slot after complexification. The reference
cutoff distribution for these mixed labels, evaluated on $f$, must
equal $S_i(E_\alpha f)$ for all sufficiently large $i$ for that test,
including contacts. Each test subspace used for generation is the
range of a specified mixed insertion followed by the fixed complex-linear
change of field components used in reconstruction. In each bounded
open region these subspaces generate the full local polynomial algebra.
Each mixed label must be allowed by its mixing prescription and
its insertion map must send each test to a field test supported
within its support. Require gauge
invariance of the reconstructed field matrix elements, separation of
the specified states including all local vacuum-generated vector
states, the action normalization on both Schwinger insertions and
field matrix elements, and implementation of translations by the
normalized charges. Impose the remaining local matching conditions
of Hypothesis~\ref{hyp:ch10-YM-package} at these same spacings.

\par\smallskip\noindent\emph{Translation of the gauge equations.}
Index the equations $\mathcal W_a(X,v)=0$ of the reconstructed
prescription by $a$.
Assign to each a local row $r_a$ and scalar joint test $f_a$,
covering every prescribed row and test. In every term use precisely
the mixed labels of that term. Let $R_a(X)$ be the sum obtained
from the local row by applying its test maps to $f_a$, encoding
each resulting test by the corresponding $E_\alpha$, evaluating
the joint array $X$ and weighting by the row coefficients.
At least one $R_a$ must distinguish the joint readings of two families
of continuous complex multilinear forms normalized in degree zero.
Write $C_r$ for the contact
distribution of row $r$. For a perturbation $v$ of the prescribed
relevant and marginal coordinates let
$(\delta v)_{g,j}=(gv-v)_j$ in the Ward case, or
$\delta v=dv$ for the specified BRST differential.
Require for every array $X$ and perturbation $v$ that
\begin{equation}
 \mathcal W_a(X,v)=R_a(X)-C_{r_a}(f_a)+B_a(X,\delta v),
 \qquad B_a(X,0)=0 .
\end{equation}
For each defect component $j$ require finitely many equations and
coefficients recovering that component at $S=S_{\mathrm{YM}}$,
\begin{equation}
 \sum_{\ell=1}^{m_j} b_{j\ell} B_{a_{j\ell}}(S,z)=z_j
 \qquad\text{for every defect array }z .
\end{equation}
This is a sufficient condition on the response to perturbations.
Completeness of the physical coordinate list is an independent input.

\par\smallskip\noindent\emph{Regulator comparisons.}
For each of the six regulator classes in the removal condition of
Definition~\ref{def:ym-identification},
index the reconstructed comparisons bijectively by one reference
and the listed local directions of that class. An absent class has
only the reference. Require convergence of every comparison array
at cutoff on all joint tests to its specified limiting distribution.
For each $E_\alpha f$ the reference must agree eventually with
$S_i(E_\alpha f)$, and each variant with the local cutoff evaluation
on $f$ for those mixed labels in the scheme with that insertion
present. These agreements include contacts and may have thresholds
depending on the test. At each order require the complex span of
the $E_\alpha f$ to be dense in the joint Schwartz space.

\par\smallskip\noindent\emph{Transfer of the local witnesses.}
For the full algebra of positive-time local test polynomials require
a map $\iota$ into the reconstructed Hilbert space with
\begin{equation}
 \iota 1=\Omega_{\mathrm{loc}},\qquad
 \langle\iota u,\iota v\rangle
     =S_{\mathrm{loc}}\big((\Theta_{\mathrm{loc}}u)v\big).
\end{equation}
Here reflection is antilinear and reverses the word order. Require
that the separated connected witness of
Hypothesis~\ref{hyp:ch10-YM-package} can be chosen with the specified
mixed labels and real compactly supported Schwartz tests. Require
also that each vector-valued one-field Schwartz test is a finite sum
of tests from the selected component spaces. This last condition is
separate from local algebra generation.
\end{hypothesis}

\paragraph{Reading an exact blocking process.}
One additional check is available when the blocking kernels are given.
Start a common measurable state space by a Markov kernel from the
stationary path law of row $i$, then push the resulting probability
$\nu_{i,k}$ forward by the prescribed Markov kernel at each step.
Let $v_{i,k}(\nu)$ be the converted real reading of its observed box
marginal. Require that the initial marginal equal the calibration law
at depth $N=N(i)$ and that the initial state law lie in a prescribed
forward invariant set of laws. On this set, whenever the reading lies
in the controlled interval, require the observation after one pushforward
to equal $f_{k,N}(x_{k,N},v_{i,k}(\nu))$ along the selected sector.
Markov normalization preserves probability. Initial calibration and
induction give $v_{i,k}(\nu_{i,k})=u_{k,N}$ for $0\le k\le N$.
Thus the chart's seventh-order remainder bound holds at every observed
step, the terminal reading is the fixed target and the initial reading
tends to zero. The observation maps, the one-step identity and the
uniform chart bound must be justified for the proposed blocking scheme.

\par\smallskip\noindent\emph{Consequences of stationary matching.}
By the calibration in Theorem~\ref{thm:YM-identification}, both
converted probes equal $\operatorname{Re}\phi(r_N(t))$ near zero.
Their derivatives at zero are $d_N\ne0$. Hence for some common
admissible normalized variation both readings differ from $g_N$.

For each mixed tuple and each joint scalar test, eventual equality
at cutoff and uniqueness of the limit give
$S_{\mathrm{loc},\alpha}(f)=S_{\mathrm{YM}}(E_\alpha f)$.
Apply this equality term by term in $R_a$.
Theorem~\ref{thm:YM-identification} yields
$R_a(S)=C_{r_a}(f_a)$, including all contact terms.
Thus $\mathcal W_a(S,0)=0$. If every equation holds at $v$,
then every $B_a(S,\delta v)$ vanishes, whence the recovery formula
gives $\delta v=0$. This excludes a breaking perturbation on the
prescribed coordinates. The distinguishing row rules out a system
of identically vanishing residuals.

The reference comparison converges to $S$ on each $E_\alpha f$.
For a variant, subtract and add the local reading with the insertion
removed. The difference tends to zero and the second term tends to
the matched local value by Theorem~\ref{thm:YM-identification}.
Thus each comparison limit agrees with $S$ on the encoded tests.
Complex linearity and continuity of the limiting distributions
extend the equality by density to every joint Schwartz test.

Let $q$ be the centered positive-time polynomial of positive OS norm.
Pairing with $1$ and with $q$ shows
$\langle\Omega_{\mathrm{loc}},\iota q\rangle=0$ and $\|\iota q\|^2>0$.
Cyclicity and approximation by compactly supported test polynomials
give a local observable whose vacuum vector has nonzero centered part.
One of its symmetric real and imaginary parts then has positive
variance. When the bounded completion is used,
$W_{\mathrm{loc}}^{-1}\iota q$ is nonzero and orthogonal to
$\Omega_{\mathrm b}$.

For the mixed witness of order $n\ge3$, the common-test equality
applies to each subset of slots in its original order. The partition
identity \eqref{eq:truncated-partition-identity} therefore gives the
same nonzero connected Schwinger moment. The insertion maps preserve
disjointness of supports. To see that a connected real-time moment
of this order survives, localize the compact supports into small
pieces. Near each tuple of distinct points some rotated time axis
strictly orders the slots. A finite refinement, multilinearity,
covariance and permutation symmetry yield an ordered tuple with
nonzero connected moment. In the ordered tube representation,
each term of the partition polynomial uses each slot once.
Integrating one slot at a time therefore gives an ordered point
tuple, with times $t_1<\cdots<t_n$, at which the connected value
is nonzero.

Use the same shrinking smooth smearing in each occurrence of a
given slot, and the common complex time shifts $zt_j$ for
$\operatorname{Im}z>0$. At $z=\mathrm i$ the ordinary submoments
converge to the corresponding point readings. Their finite
connected polynomial is consequently nonzero for some fixed
smearing. It is analytic in the upper half-plane and continuous
up to the real axis by the smeared tube representation. Indeed,
weak boundary convergence is uniform on compact families of
translated tests by equicontinuity. On the real axis the same
polynomial gives connected Wightman moments of translated tests.
If all vanished, reflection and analytic uniqueness would force
vanishing also at $\mathrm i$. Uniqueness of reconstruction
identifies this boundary with the chosen one.
Expand the resulting real-time tests in finite
sums from the selected spaces. Additivity in each slot gives a
nonzero summand, excluding Wick factorization for the selected
fields. The order is preserved, although the labels and smearings
may change.

\begin{theorem}[Physical observable reconstruction]
\label{thm:reconstruction}
Assume Hypothesis~\ref{hyp:ch12-OS-package}.  Then the limiting gauge-invariant Schwinger functional reconstructs a relativistic quantum field theory \((\mathcal H,U,\Omega,\mathfrak A_{\mathrm{obs}})\) satisfying the Wightman axioms on the physical observable sector.  Here \(\mathfrak A_{\mathrm{obs}}\) is the local polynomial
field algebra of \Cref{def:observable-qft}; under the additional
condition \Cref{def:strong-net-reconstruction},
\eqref{eq:strong-local-field-net} defines the associated bounded local
net \(\mathfrak A_\phi\).  The representation \(U\) has joint translation spectrum in the closed forward light cone, the vacuum is cyclic for \(\mathfrak A_{\mathrm{obs}}\), spacelike separated local field-polynomial observables commute on the common invariant domain, and the Hamiltonian \(H\) is nonnegative and self-adjoint.  \begingroup{}On the ordered positive-time core of the cyclic local-field reconstruction,
\begin{equation}
 e^{-tH}[G]=[\tau_tG],
 \qquad
 \langle[F],e^{-tH}[G]\rangle
 =S_{\mathrm{YM}}\!\left((\Theta_{\mathrm{BU}}F)\tau_tG\right),
 \qquad t\ge0.
 \label{eq:ch12-reconstruction-core-semigroup}
\end{equation}
The contraction semigroup extends uniquely to \(\mathcal H\) by density and
contractivity.\endgroup{}  If the Euclidean cluster property holds in the form \eqref{eq:ch12-os-cluster-matrix} on a dense local core, then \(\ker H=\mathbb C\Omega\).
\end{theorem}

\begin{proof}
The specified full-Schwartz extension in Hypothesis~\ref{hyp:ch12-OS-package}, rather than the regularized probability law or its moments, supplies every condition in Definition~\ref{def:ch12-reconstructible-family}.  Theorem~\ref{thm:ch12-os-reconstruction} therefore gives the Wightman theory, positive-energy Poincar\'e representation, local observable fields, cyclic vacuum, and nonnegative Hamiltonian.  The quotient-semigroup part of the same construction, with the convention in \eqref{eq:os-positive-time-translation-convention}, gives \eqref{eq:ch12-reconstruction-core-semigroup} \cite[Section~4]{r8}.  \begingroup{}If the optional strong-net condition is imposed, it supplies essential self-adjointness, strong commutation, and global net cyclicity.  The proof of \Cref{prop:axiomatic-endpoint} then gives isotony, Poincar\'e covariance, bounded-operator locality, and cyclicity for the explicitly generated net \(\mathfrak A_\phi\).\endgroup{}  The final assertion follows from Corollary~\ref{cor:ch12-euclidean-cluster-vacuum}.
\end{proof}

\begin{theorem}[Conditional persistence of the continuum spectral gap]
\label{thm:conditional-continuum-gap}
Assume Hypotheses~\ref{hyp:ch12-OS-package}, \ref{hyp:ch11-YM-OS-convergence}, and \ref{hyp:ch11-YM-uniform-gap}, including the stated vacuum-preserving bounded-to-local unitary and physical-time semigroup matching.  Then the cutoff physical Hamiltonian forms converge to the reconstructed continuum Hamiltonian form in the generalized Mosco sense, the vacuum projections converge in the comparison system, and
\begin{equation}
 \mathcal E(u)
 \ge
 m_*\|(I-P)u\|^2
 \qquad
 \bigl(u\in\operatorname{Dom}(H^{1/2})\bigr),
 \label{eq:ch12-final-poincare}
\end{equation}
where \(P=|\Omega\rangle\langle\Omega|\).  Consequently,
\begin{equation}
 \ker H=\mathbb C\Omega,
 \qquad
 \operatorname{spec}(H)
 \subset
 \{0\}\cup[m_*,\infty).
 \label{eq:ch12-final-gap}
\end{equation}
\end{theorem}

\begin{proof}
Theorem~\ref{thm:reconstruction} constructs the continuum Hilbert space and physical-time semigroup. Let \(\mathcal H_{\mathrm b}\) be the bounded-algebra limit in Hypothesis~\ref{hyp:ch11-YM-OS-convergence}, with generator \(H_{\mathrm b}\) and vacuum \(\Omega_{\mathrm b}\). Let \(\mathcal H_{\mathrm{loc}}\) be the local reconstructed space with vacuum \(\Omega_{\mathrm{loc}}\) and generator \(H_{\mathrm{loc}}=H\). The matching premise of Hypothesis~\ref{hyp:ch12-OS-package} supplies the vacuum-preserving unitary \(W_{\mathrm{loc}}\) and the identity
\begin{equation}
 W_{\mathrm{loc}}e^{-tH_{\mathrm b}}=e^{-tH_{\mathrm{loc}}}W_{\mathrm{loc}}
 \quad(t\ge0),
 \qquad
 W_{\mathrm{loc}}H_{\mathrm b}W_{\mathrm{loc}}^*=H_{\mathrm{loc}}.
\end{equation}
The generator identity, including equality of transported domains, follows from uniqueness of the generator of a strongly continuous semigroup and is independent of the gap conclusion. It is not obtained from a probability representation of unflowed local fields. Theorem~\ref{thm:ch11-YM-spectral-interface}, applied to the bounded common algebra and the same stationary cutoff family, gives generalized Mosco convergence to the form of \(H_{\mathrm b}\), vacuum compatibility, and cutoff-to-limit gap transfer. Transporting the limiting comparison map through \(W_{\mathrm{loc}}\) preserves all comparison inner products, strong and weak convergence, vacuum projections, and both Mosco inequalities; hence the limiting form is the form of \(H_{\mathrm{loc}}\). The arbitrary norm-dense cutoff core in \eqref{eq:ch11-YM-dense-core-decay} need not lie in the cylinder algebra: the dense-core criterion first gives
\begin{equation}
 \langle v,e^{-tH_a}v\rangle\le e^{-m_*t}\|v\|^2,
 \qquad v\perp\Omega_a,\quad t\ge0.
\end{equation}
On centered images of \(\mathscr C\), this gives a dense cutoff core in the vacuum complement because \(I-P_a\) is continuous and the quotient image of \(\mathscr C\) is dense in the full cutoff space. The same criterion gives \eqref{eq:ch12-cutoff-poincare}, and Theorem~\ref{thm:continuum-poincare} transfers it to \eqref{eq:ch12-final-poincare} for the transported local-field form. If Proposition~\ref{prop:ch10-RG-clustering-provenance} supplies the cutoff decay on such a dense bounded core along the selected admissible cutoff family, its calibrated common exponent is \(m_{\mathrm{RG}}\); otherwise \(m_*\) is the independent common-rate input. Neither passage requires uniform raw decay prefactors or the regularized probability-law moment hypotheses. Corollary~\ref{cor:ch12-no-pollution} gives \eqref{eq:ch12-final-gap}.
\end{proof}

\begin{theorem}[Positive continuum mass gap]
\label{thm:continuum-gap}
Under the hypotheses of Theorem~\ref{thm:conditional-continuum-gap}, the reconstructed observable Yang-Mills theory has a physical mass gap at least \(m_*\).  For every pair of vectors \(u,v\in\mathcal H\),
\begin{equation}
 \left|
 \langle u,e^{-tH}v\rangle
 -
 \langle u,\Omega\rangle\langle\Omega,v\rangle
 \right|
 \le
 e^{-m_*t}
 \|(I-P)u\|\,\|(I-P)v\|
 \label{eq:ch12-final-clustering}
\end{equation}
for all \(t\ge0\).  The joint energy-momentum spectrum has no point with energy component in \((0,m_*)\).
\end{theorem}

\begin{proof}
Nontriviality in Hypothesis~\ref{hyp:ch12-OS-package} implies \(P\neq I\), so the spectral inclusion \eqref{eq:ch12-final-gap} is nonvacuous and defines a physical mass gap in the sense of Definition~\ref{def:physical-mass-gap}.  The spectral inclusion \eqref{eq:ch12-final-gap} and Theorem~\ref{thm:semigroup-gap} give
\begin{equation}
 \|e^{-tH}(I-P)\|
 \le
 e^{-m_*t}.
 \label{eq:ch12-final-semigroup-bound}
\end{equation}
Since \(e^{-tH}P=P\), subtracting the vacuum matrix coefficient and applying Corollary~\ref{cor:ch12-mixed-decay} proves \eqref{eq:ch12-final-clustering}.  The Hamiltonian is the time-translation generator of the Poincar\'e representation, so every joint spectral point has energy coordinate in \(\operatorname{spec}(H)\).  Equation~\eqref{eq:ch12-final-gap} excludes energy in \((0,m_*)\).
\end{proof}

\begin{corollary}[Uniform susceptibility bound for local observables]
\label{cor:ch12-local-susceptibility}
Let \(A\) be a reconstructed gauge-invariant local
field-polynomial operator on the common invariant domain containing
\(\Omega\), or a bounded local observable of the associated net when
that additional net is available, and set
\begin{equation}
 \psi_A
 =
 (A-\langle\Omega,A\Omega\rangle)\Omega.
 \label{eq:ch12-centered-local-vector}
\end{equation}
Under the hypotheses of Theorem~\ref{thm:continuum-gap},
\begin{equation}
 \int_0^\infty
 \langle\psi_A,e^{-tH}\psi_A\rangle\,\mathrm dt
 \le
 \frac1{m_*}\|\psi_A\|^2.
 \label{eq:ch12-local-susceptibility}
\end{equation}
\end{corollary}

\begin{proof}
The vector \(\psi_A\) is orthogonal to \(\Omega\).  Apply \eqref{eq:ch12-susceptibility-bound} with \(m=m_*\).
\end{proof}

\begin{corollary}[Dense observable decay is sufficient]
\label{cor:ch12-observable-decay-sufficient}
\begingroup{}
Suppose Hypothesis~\ref{hyp:ch12-OS-package} holds, put
\(P_0=E_H(\{0\})\), and suppose the reconstructed local observable vectors,
centered by \(I-P_0\), form a dense subspace of
\((I-P_0)\mathcal H\).  If there exists \(m>0\) such that every such centered
local vector \(\psi_A\) satisfies
\endgroup{}
\begin{equation}
 \langle\psi_A,e^{-tH}\psi_A\rangle
 \le
 C_A e^{-mt}
 \label{eq:ch12-local-channel-decay}
\end{equation}
with \(C_A<\infty\), then the full physical Hamiltonian has gap at least \(m\).
\end{corollary}

\begin{proof}
Apply Theorem~\ref{thm:ch12-dense-decay-gap} to the dense set of centered local vectors.  The constants may depend on the observable; only the exponent \(m\) must be common.
\end{proof}

\begingroup{}
\begin{proposition}[Clustering route to the reconstructed continuum gap]
\label{prop:ch12-clustering-route-gap}
Assume Hypothesis~\ref{hyp:ch12-OS-package}, and let \(\omega\) be the selected stationary bounded-cylinder state satisfying the continuum common-rate estimate of Theorem~\ref{thm:ch10-cluster-limit}, under its stated bounded-core clustering and convergence hypotheses. Its reflected form \(q_{\mathrm b}(F,G)=\omega((\Theta_{\mathrm{cyl}}F)G)\) is positive semidefinite on the bounded positive-time algebra. Require a vacuum-preserving unitary \(W_{\mathrm{loc}}\) from its OS completion onto the full local reconstruction and the physical-time matrix identity
\begin{equation}
 \langle W_{\mathrm{loc}}[F],e^{-tH}W_{\mathrm{loc}}[G]\rangle
 =\omega((\Theta_{\mathrm{cyl}}F)\tau_tG)
 \qquad(t\geq0)
\end{equation}
on the bounded compact positive-time core \(\mathscr C_{+,c}\), with the same reflection and translation conventions. Require that the centered images of this core are dense in the entire reconstructed vacuum complement. These state, reflection, translation, physical-time, and full-sector matching requirements are additional premises; regularized probability moments do not imply them. Then
\begin{equation}
 \ker H=\mathbb C\Omega,
 \qquad
 \operatorname{spec}(H)
 \subset\{0\}\cup[m_{\mathrm{cl}},\infty).
 \label{eq:ch12-clustering-route-gap}
\end{equation}
No generalized Mosco convergence is used in this implication.
\end{proposition}

\begin{proof}
\begingroup{}
Let \(F\in\mathscr C_{+,c}\) satisfy \(\omega(F)=0\).  Choose \(\delta>0\) and \(s>2\delta\) so that
all nonconstant coordinate test-function supports of \(F\) lie in the strict slab
\begin{equation}
 \delta<x_0<s-\delta.
 \label{eq:ch12-clustering-route-slab}
\end{equation}
Set
\begin{equation}
 \widetilde F=\tau_s\Theta_{\mathrm{cyl}}F.
 \label{eq:ch12-clustering-route-reflected-shift}
\end{equation}
The strict slab makes \(\widetilde F\) positive-time and bounded.
Hermiticity of the reflected form gives
\begin{equation}
 \omega(\Theta_{\mathrm{cyl}}F)
 =q_{\mathrm b}(F,1)
 =\overline{q_{\mathrm b}(1,F)}
 =\overline{\omega(F)}=0.
 \label{eq:ch12-clustering-route-hermiticity}
\end{equation}
Translation invariance gives \(\omega(\widetilde F)=0\).  The assumed physical-time
matrix identity and Euclidean translation invariance yield, for \(t\ge0\),
\begin{align}
 \left|\langle W_{\mathrm{loc}}[F],e^{-tH}W_{\mathrm{loc}}[F]\rangle\right|
 &=\left|
 \omega((\Theta_{\mathrm{cyl}}F)\tau_tF)
 \right|\notag\\
 &=\left|
 \omega(\widetilde F\tau_{t+s}F)
 \right|\notag\\
 &\le C_{\widetilde F,F}e^{-m_{\mathrm{cl}}(t+s)}
 \le C_Fe^{-m_{\mathrm{cl}}t}.
 \label{eq:ch12-clustering-route-decay}
\end{align}

Define
\begin{equation}
 \mathcal D_c
 =\left\{
 W_{\mathrm{loc}}[F-\omega(F)\mathbf1]:F\in\mathscr C_{+,c}
 \right\},
 \qquad
 P_\Omega=|\Omega\rangle\langle\Omega|.
 \label{eq:ch12-clustering-route-core}
\end{equation}
The matching preserves the constant vacuum, so
\(\langle\Omega,W_{\mathrm{loc}}[F]\rangle=\omega(F)\).
The required full-complement density is precisely
\begin{equation}
 \overline{\mathcal D_c}=(I-P_\Omega)\mathcal H.
 \label{eq:ch12-clustering-route-density}
\end{equation}
Every \(v\in\mathcal D_c\) has the centered bounded representative
\(F-\omega(F)\mathbf1\), so
\eqref{eq:ch12-clustering-route-decay} applies to all of \(\mathcal D_c\).
\endgroup{}
Let \(P_0=E_H(\{0\})\).  Applying
\Cref{lem:ch12-semigroup-limit} to \eqref{eq:ch12-clustering-route-decay}
gives \(\|P_0v\|^2=0\) for every \(v\in\mathcal D_c\), and hence
\(\mathcal D_c\subset(I-P_0)\mathcal H\).  Since
\(\Omega\in\ker H\), one has \(P_\Omega\le P_0\), so
\begin{equation}
 (I-P_\Omega)\mathcal H
 =\overline{\mathcal D_c}
 \subset(I-P_0)\mathcal H
 \subset(I-P_\Omega)\mathcal H.
 \label{eq:ch12-clustering-route-vacuum-inclusions}
\end{equation}
Thus \(P_0=P_\Omega\), \(\ker H=\mathbb C\Omega\), and
\(\mathcal D_c\) is dense in \((I-P_0)\mathcal H\).  The common-rate
estimate \eqref{eq:ch12-clustering-route-decay} and
\Cref{thm:ch12-dense-decay-gap} prove the spectral inclusion in
\eqref{eq:ch12-clustering-route-gap}.  Separately, the nontriviality clause
of \Cref{hyp:ch12-OS-package}, together with the just-proved identity
\(\ker H=\mathbb C\Omega\), ensures that the physical positive-energy sector
is nonempty; this does not follow from clustering. The implication uses neither
\Cref{hyp:ch10-compact-package} nor \Cref{hyp:ch10-moment-package}; if the
bounded-core matrix identity or density in the entire reconstructed vacuum
complement is not supplied, the proposition gives no full physical gap.
\end{proof}

The bounded-core continuum clustering estimate yields the reconstructed
gap through \Cref{prop:ch12-clustering-route-gap} only under its independent
physical-time matrix matching and density assumptions for the full vacuum complement.
That implication uses neither the moments of the regularized law
nor the cutoff convergence package, generalized Mosco convergence,
Appendix~\ref{ch:spectral-convergence}, or Appendix~\ref{app:mosco}. Cutoff-dependent raw
prefactors cannot in general be passed directly to the limit. The dense-core
criterion first upgrades cutoff decay to a canonical operator bound. Generalized
Mosco convergence is the systematic framework used in the primary route to
transport that bound and identify the local reconstructed generator through
the specified unitary matching; it is not the only possible semigroup
framework. The direct route does not discharge the top-level spectral-convergence
hypothesis or establish its independent matching premises.
\endgroup{}

\begin{theorem}[Conditional Yang-Mills construction]
\label{thm:main-construction}
Assume Hypotheses~\ref{hyp:ch12-OS-package}, \ref{hyp:ch11-YM-OS-convergence}, and \ref{hyp:ch11-YM-uniform-gap}, including the specified local extension, full sector generation, and unitary matching of vacua and physical-time semigroups.  Then there exists a nontrivial relativistic quantum field theory of local gauge-invariant observables on \(\mathbb R^{1,3}\), identified by the conditions in Hypothesis~\ref{hyp:ch12-OS-package} as pure quantum Yang-Mills theory for the chosen compact simple gauge group, with a cyclic unique Poincar\'e-invariant vacuum and a positive-energy representation whose Hamiltonian satisfies
\begin{equation}
 \operatorname{spec}(H)
 \subset
 \{0\}\cup[m_*,\infty).
 \label{eq:ch12-main-construction-gap}
\end{equation}

In the stationary torus realization of
Hypothesis~\ref{hyp:ch12-OS-package}, the limiting mixed distributions
agree on all common tests. At separated supports the product moments
are limits of expectations under the same stationary Wilson laws used
to identify the cutoff dynamics. Both completions have nonzero
vacuum complements. The selected reconstructed fields have a nonzero
connected moment of the same order as a separated mixed witness.
The prescribed gauge equations hold without a breaking perturbation
and every listed comparison has the same limiting joint distributions.
\end{theorem}

\begin{proof}
\begingroup{}Theorem~\ref{thm:reconstruction} gives the Wightman theory of
local gauge-invariant observable fields, locality on the common invariant
domain, a cyclic vacuum, positive energy, and the Poincar\'e
representation.\endgroup{}  These conclusions use the specified local Schwinger extension, not the probability law for \(\mathcal J_{\mathrm{reg}}\). Use the identification and generation conditions of Hypothesis~\ref{hyp:ch12-OS-package}. In the stationary case the calculation following that hypothesis establishes local nontriviality, the connected witness, the gauge equations and the comparison identities independently of the spectral bound. Its independent vacuum-preserving unitary intertwines the bounded comparison semigroup with the reconstructed local semigroup, so their generators are identified before Theorem~\ref{thm:conditional-continuum-gap} gives vacuum uniqueness and \eqref{eq:ch12-main-construction-gap}. No assumption beyond the stated three packages is introduced in this assembly.

For this realization, iterating the one-step identification by the
semigroup law gives $J_i e^{-q a_{N_i}H_i}=T_i^qJ_i$ for every
integer $q\ge0$. The common cutoff vacuum fixes its rank-one
projection. For each fixed mixed tuple
and scalar joint test $f$, the reference evaluation and $S_i(E_\alpha f)$
agree eventually. Uniqueness of the limit gives
$S_{\mathrm{loc},\alpha}(f)=S_{\mathrm{YM}}(E_\alpha f)$.
Theorem~\ref{thm:YM-identification} extends this identity to every
matched scheme. On a separated product the contact term vanishes
before taking the limit. Finally the asymptotic estimate of
Theorem~\ref{thm:ch8-YM-uv-trajectory} gives
$g_N^{-2}/\log(A/a_N)\to2b_0(G)$, and composition of the prescribed
steps gives the scale relation at every pair of depths. None of
these identifications supplies the uniform exponent in
Hypothesis~\ref{hyp:ch11-YM-uniform-gap}.
\end{proof} 
The reconstruction and spectral arguments apply once the local continuum package and both bounded-algebra cutoff hypotheses have been verified for the specified objects. Hypothesis~\ref{hyp:ch12-OS-package} includes the independently renormalized local Schwinger extension, its Euclidean covariance, locality, reflection positivity, qualitative clustering, reconstruction regularity, nontriviality, observable identification, and regulator removal. In the combined application it also includes the vacuum-preserving unitary matching of the full bounded and local physical spaces and semigroups. Hypothesis~\ref{hyp:ch11-YM-OS-convergence} supplies bounded common-core convergence of OS forms and physical-time matrix elements, independently of local-field probability moments. Hypothesis~\ref{hyp:ch11-YM-uniform-gap} supplies common-rate decay on norm-dense cutoff vacuum-complement cores, and \Cref{prop:dense-gap-criterion} upgrades that decay to the cutoff-uniform physical Poincar\'e inequality. The local continuum and matching inputs, the cutoff convergence, and the regulator-uniform coercivity are distinct requirements; none follows from reflection positivity, asymptotic freedom, fixed-resolution regularization, or Mosco convergence alone.

The role of spectral geometry is consequently precise.  It provides intrinsic cutoff forms, Poincar\'e and conductance formulations of coercivity, positive multiscale decompositions, IMS and Feshbach-Schur mechanisms, and a stable continuum passage.  It does not replace the dynamical estimate that the physical coercivity constant remains bounded below by a positive number along the asymptotically free trajectory.  Once that estimate and the continuum Osterwalder-Schrader package are established, Theorems~\ref{thm:reconstruction}-\ref{thm:main-construction} complete the passage from Euclidean gauge-invariant data to a relativistic Yang-Mills theory with a positive physical mass gap.

\section{Physical coercivity, universality and confinement}
\label{ch:optional}
\bookmark[level=1,dest=appendix.N]{Appendix N. Physical coercivity, universality and confinement}
\Dtopic{note.14.0}{Physical normalization and the matching window}
Gauge invariance, reflection positivity and the transfer-matrix structure of Wilson's compact-group lattice action provide a nonperturbative regularization with a positive physical Hilbert-space interpretation \cite{r7,r11,r12,r13}.  The spectral comparisons use time-normalized transfer Dirichlet forms, equivariant geometry on finite gauge-configuration spaces, positive multiscale decompositions, exact gauge-covariant coarse graining, renormalization-group coordinates, continuum compactness, and convergence of spectral structures. The ultraviolet trajectory and control of its complete effective action, the terminal spectral estimate, and continuum reconstruction are separate inputs. Along the exact chain both defects vanish; if the vacuum is cyclic for the transfer operator and the coarse time-zero multiplications at every step, the terminal Hamiltonian is the cutoff Hamiltonian in unitarily equivalent variables. Without cyclicity, every nonzero exact complement retains its separate spectral obligation. The conductance branch uses one different comparison at the matching scale: a reversible compression onto the coarse time-zero observables, with complementary transfer-form coercivity and a cross estimate.  In this formulation the mass gap is not identified with a formal inverse correlation length or with a dimensionless gap of a one-step transfer matrix.  It is the lower edge of the positive spectrum of the continuum Hamiltonian reconstructed from reflection-positive Euclidean data, in the precise sense required by the Clay problem \cite{r5,r8,r9}.

The finite-cutoff Wilson theory, the abstract spectral equivalences, the gauge-equivariant geometric constructions, the positive heat-semigroup decompositions, the fixed strong-coupling estimates, the functional-analytic form of multiscale gap transport, the compactness criteria, and the generalized Mosco convergence arguments can all be formulated and proved independently of the unresolved four-dimensional dynamics.  In particular, if an asymptotically free sequence of pure Wilson theories can be controlled through all renormalization scales, if the corresponding physical forms satisfy a cutoff-uniform coercivity estimate, if the renormalized observable fields converge to a nontrivial Osterwalder-Schrader theory identified as Yang-Mills, and if the vacuum components and energies of limiting form-domain vectors can be recovered in the physical comparison, then the limiting Hamiltonian has a positive spectral gap and no low-energy spectral pollution can occur.

The central estimate required by this implication is the physical Poincar\'e inequality
\begin{equation}
 \mathcal E_a(F,F)
 \geq
 m_*\,\bigl\|(I-P_a)F\bigr\|_{\mathcal H_a}^{2},
 \qquad m_*>0,
 \label{eq:ch13-physical-coercivity}
\end{equation}
where \(\mathcal E_a\) is the quadratic form of the cutoff Hamiltonian, \(P_a\) is the vacuum projection, and the constant \(m_*\) is uniform in the lattice spacing, volume, and number of renormalization steps.  Once \eqref{eq:ch13-physical-coercivity} is combined with vacuum-compatible convergence of the forms, the continuum conclusion is the spectral inclusion
\begin{equation}
 \operatorname{spec}(H)
 \subset
 \{0\}\cup[m_*,\infty).
 \label{eq:ch13-continuum-gap}
\end{equation}
The implication from \eqref{eq:ch13-physical-coercivity} to \eqref{eq:ch13-continuum-gap} is an operator-theoretic theorem.  The unresolved issue is the derivation of \eqref{eq:ch13-physical-coercivity} from the four-dimensional Yang-Mills dynamics along the asymptotically free continuum trajectory.

A fixed-spacing strong-coupling gap does not establish a finite continuum mass, because the continuum limit lies in a weak bare-coupling regime and because a dimensionless transfer gap must scale linearly with the temporal lattice spacing in order to represent a finite physical energy. The sufficient four-dimensional threshold proved in Appendix~\ref{ch:strong-expanded} is \(\beta_4^{\mathrm{sc}}=\log(1+1/(421e))\simeq8.73\times10^{-4}\). By contrast, the matching chart is required to lie in a controlled small-coupling range, corresponding to Wilson \(SU(3)\) parameters of order six or larger when the chart coupling agrees with the bare coupling through two loops. An illustrative quenched calibration, applicable to the nonempty exact-complement matching window and assuming a sharp certificate \(\mu_K^{\mathrm{cert}}\simeq m_{0^{++}}\), uses \(r_0m_{0^{++}}\simeq4.21\) and \(r_0=0.5\,\mathrm{fm}\) to give \(m_{0^{++}}^{-1}\simeq0.119\,\mathrm{fm}\) \cite{MorningstarPeardon1999}. The Necco-Sommer interpolation for the Wilson action, valid for \(5.7\le\beta\le6.92\), assigns that spacing \(\beta\simeq5.87\) \cite{NeccoSommer2002}. This numerical calibration is not a proved matching threshold and does not establish overlap with the strong-coupling domain.  Likewise, perturbative asymptotic freedom does not imply an infrared gap.  The discovery of the negative beta function establishes the ultraviolet weakening of the renormalized coupling \cite{r3,r4}; it does not supply a nonperturbative construction of the continuum measure, a uniform control of large fields, or a coercive estimate on the full physical vacuum complement.  The proof problem is precisely to connect these ultraviolet and infrared facts without inserting a mass scale by hand and without assuming the phase structure that the argument is meant to establish.

\Dtopic{note.14.1}{Geometry and the transfer form}
The spectral estimates use the original Yang-Mills measure. Positive operator decompositions supply gauge-covariant localization and quadratic-form bounds for the physical transfer operator. Local heat-kernel asymptotics describe the ultraviolet geometry. Control of the bottom of the interacting infinite-volume Hamiltonian requires a separate inequality; replacing the measure by a spectral-action ansatz would change the theory.

At finite volume the spatial link configuration space is a compact product of copies of the gauge group, acted on isometrically by the product gauge group at the vertices.  The quotient is generally singular because stabilizer dimensions can jump.  Working equivariantly on the smooth configuration manifold, rather than assuming a global smooth gauge slice, permits one to identify vertical gauge directions through the infinitesimal gauge action and horizontal directions through its orthogonal complement.  The zero modes of the associated covariant Laplacian are then characterized by holonomy stabilizers, not by the incorrect assertion that every coordinate-constant adjoint field is covariantly constant.  This distinction becomes important whenever reducible connections or nontrivial stabilizers occur.

The transfer Hamiltonian defines a closed physical Dirichlet form on gauge-invariant states.  The gap problem is therefore a weighted Poincar\'e problem on the physical configuration space.  This viewpoint makes available several geometric mechanisms.  Local convexity or Hessian estimates can yield patchwise Poincar\'e inequalities.  Cheeger-type conductance bounds can control tunnelling between patches.  Gauge-invariant IMS decompositions can combine local estimates while displaying the localization error explicitly.  Feshbach-Schur reduction can isolate a low-energy sector and quantify its coupling to the high-energy complement.  None of these mechanisms alone proves mass generation, but each converts a qualitative infrared assertion into a precise coercive estimate that can be tested against the exact renormalization flow.

A multiscale Gaussian or quadratic reference operator should be decomposed through positive pieces of the form \(C_j=A_jA_j^*\), or through exact positive heat-time shells, rather than through an uncontrolled difference of positive compressions.  Positive heat-semigroup decompositions preserve the operator order needed for Gaussian integration and admit quantitative off-diagonal estimates.  Finite-range decompositions of scalar and elliptic Gaussian fields demonstrate that positivity and locality can coexist \cite{BGM2004,Bauerschmidt2013}.  Extending this compatibility uniformly to the gauge-covariant background-dependent operators required by a four-dimensional non-Abelian RG requires uniform model-dependent estimates.

At the continuum stage the relevant spectral tool is convergence of closed forms on varying Hilbert spaces.  The cutoff Osterwalder-Schrader Hilbert spaces are not canonically identical as the lattice spacing changes.  Generalized Mosco convergence provides a natural way to formulate convergence of resolvents and semigroups after comparison maps have been constructed, while keeping track of the vacuum projections and the physical energy normalization \cite{r21}.  Well-defined strong resolvent convergence preserves a common open spectral interval uniformly excluded from the cutoff spectra.  In the present application, vacuum-compatible recovery transfers \eqref{eq:ch13-physical-coercivity} to the complement of the specified limiting vacuum.  Identifying the limiting generator with the reconstructed physical Hamiltonian and establishing nontriviality remain separate requirements.

The physical quadratic form connects the transfer construction, scale comparison, coercivity estimates, and continuum Hamiltonian.  At fixed cutoff it is derived from the transfer operator.  Under exact blocking its retained restriction is transported without defects, and is unitarily equivalent to the full operator when the cyclicity condition holds; a proper exact range still requires its complementary bound. At the matching single-slice comparison it is controlled by the two-block transfer-form estimate.  At an intermediate matching scale it is estimated by local geometry, conductance, and spectral reduction.  In the continuum it converges as a closed form and determines the Hamiltonian.  A lattice correlation length, a transfer eigenvalue, a rate in physical Euclidean time and a Minkowski mass enter at different points in this comparison. Additive errors must be converted into units of physical energy before a common continuum lower bound can be read off.

A Cheeger inequality is useful only after a cutoff-uniform conductance lower bound has been proved for the interacting measure.  An IMS formula is useful only after the localization regions and their boundary terms have been controlled uniformly.  A Feshbach map is useful only after the high-energy block is separated and the coupling operator is quantitatively small.  Mosco convergence is useful only after tightness, identification of the continuum observable core, and convergence of physical-time matrix elements have been established.  Spectral terminology cannot replace any of these dynamical estimates.  Its contribution is to state them in a form that closes the proof once the required estimates are available.

\Dtopic{note.14.2}{Possible mechanisms for infrared coercivity}
The remaining difficulty is concentrated in the passage from the asymptotically free ultraviolet trajectory to a uniformly coercive infrared theory.  The constructive renormalization programme of Ba\l aban developed small-field and large-field estimates for non-Abelian lattice gauge theories and established ultraviolet stability results in four dimensions \cite{r15,r27,r16,r67,r17}.  These works show that exact block transformations, background fields, polymer expansions, and large-field localization can be organized with quantitative bounds.  They do not, by themselves, provide the complete continuum Osterwalder-Schrader construction with a cutoff-uniform physical mass gap required here.  In particular, ultraviolet stability is not the same as a theorem that the tuned trajectory reaches a region with a positive physical Poincar\'e constant.

A complete proof must control several interacting phenomena simultaneously.  The first is the marginal running of the gauge coupling over a number of scales of order \(\log a^{-1}\).  The second is the summability of all irrelevant and large-field activities over the same scale range.  The third is the preservation of exact gauge identities and the complete extraction of every relevant and marginal counterterm.  The fourth is the emergence of a physical infrared scale rather than a scale inserted through an auxiliary projector, gauge-fixing determinant, or mass term.  The fifth is the promotion of local or channelwise correlation estimates to an operator inequality on the entire vacuum-orthogonal physical Hilbert space.

One possibility is an overlap theorem showing that the exact ultraviolet trajectory enters a rigorously controlled strong-coupling or convergent infrared domain.  Such a result would connect the ultraviolet construction directly to the fixed-spacing polymer estimates.  A second possibility is a direct geometric estimate along the RG flow, for example a scale-uniform Poincar\'e or conductance bound that never enters the classical strong-coupling regime.  A third is a phase-continuation theorem excluding an intervening transition and transporting an infrared coercivity property across a connected region of effective interactions.  A fourth is a low-energy reduction in which IMS localization and the Feshbach-Schur map show that every physical state orthogonal to the vacuum either pays a local fluctuation energy or crosses an interface with uniformly positive conductance.

Each route has a distinct obstruction.  Domain overlap requires quantitative control far beyond perturbative small fields and must include rare large-field histories.  Direct coercivity requires a global geometric inequality for a high-dimensional, gauge-invariant interacting measure whose landscape changes with the cutoff.  Phase continuation requires a nonperturbative uniqueness or analyticity theorem strong enough to exclude a transition in the relevant parameter region.  Low-energy reduction requires a uniform description of the low sector and a proof that no collective mode drifts to zero energy as the volume and cutoff are removed.

An additional difficulty is that a finite-volume gap is automatic for a compact positivity-improving transfer operator, while a uniform thermodynamic gap is not.  Compactness at each volume does not prevent the first excited energy from tending to zero as the spatial size grows.  The strong-coupling expansion can produce a volume-uniform fixed-cutoff bound in a nontrivial parameter region, but the asymptotically free continuum trajectory begins outside that region.  Consequently, the proof must establish uniformity in three variables at once: the spatial volume, the ultraviolet cutoff, and the renormalization depth.  Any estimate that is uniform in only two of these variables is insufficient for the final continuum theorem.

A sufficient family of estimates comprises exact renormalization-group closure, summability of large-field contributions, infrared entry or direct coercivity, vacuum-sector stability and physical-time semigroup control. With the continuum reconstruction and identification hypotheses, these conditions allow the cutoff bound to pass to the local fields. Establishing them requires estimates for the four-dimensional model.

\Dtopic{note.14.3}{Constructive, stochastic and numerical comparisons}
A constructive Euclidean field theory may be obtained as a limit of regularized probability measures or Euclidean functionals satisfying enough positivity and regularity to reconstruct a relativistic quantum theory.  The scalar models constructed in two and three dimensions demonstrate how cluster expansions, phase-space localization, correlation inequalities, and Osterwalder-Schrader reconstruction can combine to produce nontrivial quantum fields \cite{r10}.  Four-dimensional non-Abelian gauge theory is harder not simply because it is marginal, but because gauge symmetry, orbit singularities, noncompact continuum field amplitudes, and the infrared phase structure must be controlled together.

Wilson's formulation gives exact gauge invariance and a nonperturbative observable algebra \cite{r7}.  Reflection positivity and the transfer-matrix construction give a physical Hilbert-space interpretation at nonzero lattice spacing \cite{r11,r12}.  Strong-coupling cluster expansions establish confinement and mass-gap phenomena in fixed-cutoff domains \cite{r13}.  These results are indispensable, but their parameter regime is not the asymptotically free continuum regime.  The constructive problem is not to reprove the strong-coupling statements, but to transport the required physical coercivity to the tuned weak-coupling trajectory without losing exact positivity and gauge invariance.

Two-dimensional Yang-Mills theory provides a complementary benchmark.  There the continuum measure and Wilson-loop expectations can be constructed through white noise, stochastic parallel transport, and heat kernels on the compact group, and lattice expectations converge to the continuum theory \cite{GrossKingSengupta1989,Driver1989}.  The exceptional simplifications of two dimensions, especially the absence of propagating transverse gluonic degrees of freedom, prevent these constructions from serving as direct models for four-dimensional mass generation.  They are nevertheless important because they demonstrate that gauge-orbit geometry, holonomy observables, and stochastic analysis can coexist in a rigorous continuum theory.

More recent stochastic-quantization results show how singular distribution-valued gauge fields can be treated while retaining gauge covariance.  The two-dimensional Yang-Mills Langevin dynamics has been constructed on a nonlinear state space of distributional connections modulo gauge, with a canonical Markov process and the Yang-Mills measure as the relevant equilibrium object \cite{ChandraChevyrevHairerShen2022}.  In three dimensions, renormalized stochastic Yang-Mills-Higgs dynamics has been constructed locally in time on a gauge-orbit state space, with counterterms chosen to preserve gauge covariance in law \cite{ChandraChevyrevHairerShen2024}.  Both constructions address singular fields, renormalization, and gauge covariance.  They do not yet supply a four-dimensional invariant Yang-Mills measure, an Osterwalder-Schrader reconstruction, or a physical mass gap.  To apply stochastic quantization to this comparison one would need a global four-dimensional construction with the same continuum state and physical time evolution as the transfer forms.

Asymptotic freedom determines the expected ultraviolet running \cite{r3,r4}.  Symanzik improvement and its gauge-theory implementations identify how irrelevant lattice operators affect continuum extrapolations and how on-shell quantities may be improved perturbatively \cite{Symanzik1983,Weisz1983,LuscherWeisz1985}.  These results guide the classification of counterterms and the formulation of scheme independence.  They do not by themselves prove the existence or uniqueness of a nonperturbative continuum measure.

Numerical lattice gauge theory provides evidence for a positive glueball spectrum and nonzero string tensions in four-dimensional pure gauge theories.  Continuum-extrapolated studies of the \(SU(3)\) glueball spectrum and systematic investigations across \(SU(N)\) groups exhibit stable positive mass scales and confining flux-tube energies \cite{MorningstarPeardon1999,AthenodorouTeper2021}.  These calculations test the expected spectrum and the conversions between physical units.  It is not a substitute for cutoff-uniform analytic estimates, because numerical continuum extrapolation cannot establish the Osterwalder-Schrader axioms, rule out an undetected vanishing spectral mode, or verify every limit interchange required by the Clay formulation.

The lattice construction supplies positivity and the transfer Hamiltonian. Constructive renormalization gives estimates by scale for the effective interactions, large fields and counterterms. Stochastic quantization provides possible continuum state spaces for distributional gauge orbits, while geometric analysis supplies local coercivity, localization and form-convergence criteria. Relating them in four dimensions requires control of a common interacting state and its observables.

\Dtopic{note.14.4}{Local fields and changes of renormalization scheme}
Identification of a gauge-invariant continuum limit as pure Yang-Mills requires local normalization data.  The limiting observable algebra must contain renormalized local fields corresponding to gauge-invariant polynomials in the curvature and its covariant derivatives, the short-distance normalization must agree with the asymptotically free Yang-Mills trajectory, the gauge identities must survive renormalization, and no auxiliary deformation may remain in the limiting action.  A theory obtained after multiplying the lattice measure by an unremoved horizon determinant, a nonlocal gauge-selector weight, or an external mass regulator would require an independent proof that the deformation disappears from all physical observables.

The same issue appears in scheme dependence.  Continuity of Schwinger functions under a change of blocking kernel or local regulator does not imply universality.  A nonperturbative universality theorem must show that, after all relevant and marginal renormalization conditions have been matched, the remaining difference lies in irrelevant directions and vanishes with the cutoff.  A representative quantitative statement would be
\begin{equation}
 \left|
 S^{(n)}_{a,\sigma}(f_1,\ldots,f_n)
 -S^{(n)}_{a,\sigma'}(f_1,\ldots,f_n)
 \right|
 \leq
 C_{n,f}\,a^{\omega}d(\sigma,\sigma'),
 \qquad \omega>0,
 \label{eq:ch13-universality-rate}
\end{equation}
for renormalization schemes \(\sigma\) and \(\sigma'\) satisfying the same normalization conditions.  The factor \(a^{\omega}\) in \eqref{eq:ch13-universality-rate} is the decisive content.  A cutoff-independent Lipschitz estimate would show stability but would not force the two continuum limits to coincide.

Perturbative improvement theory explains how lattice artifacts are organized by local higher-dimensional operators and how on-shell observables may become independent of certain discretization choices \cite{Symanzik1983,Weisz1983,LuscherWeisz1985}.  The nonperturbative theorem needed here is stronger.  It must hold along the exact interacting trajectory, be uniform in volume, control composite observable renormalization, and remain compatible with reflection positivity and the physical Hilbert-space construction.  In the RG language of the preceding sections, it requires a complete relevant-marginal coordinate system and a contraction estimate on the difference between matched trajectories.

The stress tensor provides a particularly stringent identification test.  A continuum theory with Euclidean covariance but no correctly normalized energy-momentum tensor may fail to generate the intended Poincar\'e dynamics.  The convergence of local curvature observables, the restoration of continuous rotational symmetry, and the construction of translation generators should therefore be treated as parts of the Yang-Mills identification theorem.  The same is true of topological sectors.  Different compact simple groups, and different global forms of a fixed Lie algebra, can admit different bundle classes, centers, and line operators.  A final theorem must state exactly which group and which observable theory have been constructed.

Universality is logically downstream from existence.  If the continuum limit has not first been constructed and identified, equality of two candidate limits is not a meaningful replacement for the missing construction.  Conversely, a successful construction in one admissible scheme would not automatically imply independence of every other scheme.  The clean logical order is therefore existence, identification, physical gap, and only then universality across a precisely defined class of regulators and blockings.

\Dtopic{note.14.5}{Renormalized Wilson loops and the static potential}
The mass gap and confinement are closely associated in the expected physics of pure non-Abelian gauge theory, but they are not mathematically equivalent.  The mass gap is a statement about the spectrum of the physical Hamiltonian above the vacuum.  Confinement is commonly formulated through the behavior of nonlocal observables, such as Wilson loops, or through the energy of external color sources.  A local massive theory need not exhibit an area law, and an area law at fixed lattice spacing does not by itself produce a renormalized continuum Wilson loop.

At strong lattice coupling the character expansion gives an area law for sufficiently large loops, together with a positive transfer gap in the gauge-invariant sector \cite{r7,r13}.  Passing this statement to the continuum introduces new ultraviolet problems.  Smooth Wilson loops possess perimeter divergences, and loops with cusps require additional multiplicative renormalization.  The perturbative renormalization of loop functionals and cusp singularities is well developed \cite{BrandtNeriSato1981,KorchemskyRadyushkin1987}, but a constructive continuum theorem would have to define the loop observable on the limiting probability space, prove independence of lattice approximations to the contour, and control the renormalization uniformly in the large-loop limit.

The static potential requires a further limit.  For a renormalized rectangular temporal loop \(W_R(R,T)\), the expected definition is
\begin{equation}
 V(R)
 =
 -\lim_{T\to\infty}
 \frac{1}{T}
 \log \left\langle W_R(R,T)\right\rangle,
 \label{eq:ch13-static-potential}
\end{equation}
provided the limit exists after self-energy and contour renormalization.  A continuum confinement theorem would then establish a lower bound of the form \(V(R)\geq \sigma R-C\) with \(\sigma>0\).  Neither the existence of the limit in \eqref{eq:ch13-static-potential} nor the linear bound follows solely from \eqref{eq:ch13-continuum-gap}.  They require source-dependent renormalization-group estimates and a separate control of extended observables.

The numerical evidence for both a positive glueball spectrum and nonzero string tension is strong \cite{MorningstarPeardon1999,AthenodorouTeper2021}.  In particular, the Clay problem can be solved by constructing the theory and proving the positive Hamiltonian gap without first proving a Wilson-loop area law.  A confinement theorem requires the additional extended-observable estimates even when the local Hamiltonian gap has been proved. 

\Dtopic{note.14.6}{Dependence on the global gauge group}
The official problem is formulated for compact simple gauge groups \cite{r5}.  A proof written first for \(SU(N)\) must therefore identify exactly which arguments use special features of that family.  The character expansion depends on representation growth and tensor-product multiplicities.  The structure of center sectors affects Wilson loops and electric flux.  Stabilizer strata depend on the adjoint action and on the global form of the group.  The perturbative beta-function coefficient is determined by the adjoint Casimir, while the global topology influences bundle sectors and admissible line operators.  These dependencies are finite and identifiable, but they must be checked rather than suppressed under the phrase ``compact simple group.''

The finite-cutoff positivity arguments require compactness, a faithful unitary representation, and positivity of the relevant character coefficients.  The equivariant spectral geometry requires an invariant inner product and control of stabilizers.  The renormalization analysis requires uniform representation-theoretic estimates and a complete invariant counterterm classification.  The continuum observable theory requires a group-appropriate choice of curvature polynomials and topological sectors.  A group-extension theorem should verify these inputs one by one and state the exact class of global gauge groups covered.

\Dtopic{note.14.7}{Uniformity of the complementary bounds}
Reflection positivity supplies the bridge from Euclidean dynamics to a Hilbert-space Hamiltonian.  Constructive renormalization supplies the scale-by-scale control needed to define the continuum theory.  Spectral geometry gives estimates for gauge directions, positive mode decomposition, local coercivity, low-energy reduction, and convergence of Hamiltonians.  The missing step is the dynamical theorem that the asymptotically free trajectory develops a cutoff-uniform positive coercivity scale on the full physical vacuum complement.  When the conductance estimate is established through the single-slice comparison at a coarse matching scale, the missing input includes its complementary transfer-form and cross estimates, together with the bounds in Hypothesis~\ref{hyp:ch7-eliminated-sector-coercivity} for every preceding nonzero exact complement. The chain defect budget in Hypothesis~\ref{hyp:ch7-YM-reverse-transfer-package} vanishes for exact pullbacks, and no complementary assumption is imposed on a zero complement.

A fixed-volume eigenvalue calculation can bound the energy of particular states. A perturbative beta function concerns the ultraviolet trajectory, and a local heat-kernel expansion controls short-distance coefficients. A decay estimate in a specified channel bounds the spectral measure of its insertion. To obtain the uniform inequality above, the estimates must cover the full physical vacuum complement at all sufficiently fine admissible cutoffs and uniformly in volume.

\section{Wilson estimates required for the continuum limit}
\label{sec:conclusion}
\bookmark[level=1,dest=appendix.O]{Appendix O. Wilson estimates required for the continuum limit}
\begingroup
\hypertarget{support.letter8}{}
\endgroup
Let the cutoff Hamiltonians be those of the stationary Wilson states specified in the main text, with the same normalization of physical time at every scale. Removing the spatial-volume cutoff and then the spacing cutoff changes both the Hilbert space and the vacuum projection. A positive lower bound on energy must survive both limits in the same local observable representation in which existence and the Yang-Mills identification are established. The following conditions distinguish the spectral passage from its four-dimensional dynamical hypotheses.

\Dtopic{note.15.0}{Cutoff forms and the direction of comparison}
At fixed cutoff, reflection positivity and transfer reconstruction provide the physical Hilbert space, vacuum sector, time-translation semigroup, Hamiltonian, and associated closed quadratic form. On its positive transfer support in infinite volume, coercivity on the vacuum complement, exclusion of low-energy spectrum, uniform semigroup decay, and the corresponding resolvent bounds are shown to be equivalent formulations of the same spectral property. The normalization by physical Euclidean time is essential. A dimensionless transfer contraction acquires the meaning of a mass only after the duration represented by a transfer step has been included, and that duration changes under temporal blocking. A fixed-spacing gap therefore acquires continuum significance only after this conversion and the required uniformity estimates.

Exact transfer intertwinement embeds the coarse physical sector into the fine theory, but it controls only the spectrum represented in that embedded sector. A reverse conclusion for the complete fine theory additionally requires a uniform lower bound on the degrees of freedom eliminated by blocking. The retained and complementary bounds concern distinct spectral subspaces. The model-specific coarse-to-fine use of this criterion is isolated in Hypotheses~\ref{hyp:ch7-eliminated-sector-coercivity} and~\ref{hyp:ch7-YM-reverse-transfer-package}, which require the exact weighted positive residual \eqref{eq:ch7-YM-reverse-residual}.  The forward form-comparison theorem remains a separate one-directional result with its stated direction of implication. For approximate scale transport, the logarithmic defect budget gives the correct accumulation law for multiplicative losses and separates it from additive errors measured in physical units. The lower bounds on the eliminated sectors must be established on the Wilson trajectory.

\Dtopic{note.15.1}{The limiting vacuum and local spectrum}
Different cutoffs in general define different physical Hilbert spaces through the Osterwalder-Schrader quotient and its null space. Vacuum-compatible generalized Mosco convergence controls the limiting closed form, resolvents, and semigroups without imposing an artificial identification of all cutoff spaces. When combined with a cutoff-uniform physical coercivity estimate and compatible convergence of the vacuum projections, it preserves the same lower bound on the entire limiting vacuum complement. In particular, no additional low-energy spectrum can appear solely through the limiting process. This vacuum-compatible specialization of classical spectral stability \cite[Proposition~2.5]{r21} does not require compact resolvent or convergence of individual excited eigenvalues and therefore applies equally to a continuum Hamiltonian whose positive spectrum contains continuous components.

If the renormalized Euclidean observables converge to a nontrivial Osterwalder-Schrader theory identified as pure Yang-Mills theory, if the physical-time cutoff forms converge in the required vacuum-compatible sense, and if those forms possess a common positive coercivity constant on their full vacuum complements, then reconstruction produces a relativistic physical theory with a unique vacuum and a positive Hamiltonian mass gap. The existence, nontriviality, Yang-Mills identification, and uniform cutoff coercivity appearing in this implication are, however, inputs to the conditional theorem rather than consequences of the abstract convergence argument.

The Wilson application still requires nonperturbative control of the exact asymptotically free trajectory through all scales, entry into a domain with the stated matching estimates, and a positive physical coercivity constant uniform in cutoff and volume. For every proper retained range one needs a lower bound on its orthogonal complement. Hypothesis~\ref{hyp:ch7-YM-reverse-transfer-package} fixes the relevant compression and cross-sector comparisons and their positive weighted residual. Along the exact reducing steps the transfer defects vanish. The additional construction in the limit must supply the complete local Osterwalder-Schrader data, nontriviality, Yang-Mills identification and vacuum-compatible convergence. These estimates and identifications remain hypotheses for the four-dimensional model.

The order and scope of the estimates matter. Finite-volume positivity does not imply a thermodynamic gap. A strong-coupling estimate at fixed lattice spacing does not control the weak-bare-coupling continuum limit. We assume a separate estimate for infrared mass generation. Decay estimates for individual observable channels do not imply a gap on the full physical Hilbert space unless they extend with a common decay rate to a dense physical core. Exact coarse compression does not control coarse-invisible fine states. Generalized Mosco convergence preserves a uniformly excluded spectral interval; identifying a nontrivial limiting vacuum representation requires the stated vacuum and reconstruction inputs. Finally, a positive mass gap does not by itself establish confinement or a continuum Wilson-loop area law. Each of these implications requires a separate theorem.

\Dtopic{note.15.2}{Common family of states and spacings}
The Wilson application requires the exact gauge-invariant Wilson renormalization trajectory with uniform control of all generated interactions, counterterms, large-field histories, boundary terms, and gauge-orbit strata. One must prove that this trajectory reaches a precisely specified infrared domain in which the complete physical transfer operator has a volume-uniform gap. One must then establish a physical lower bound for every sector eliminated at each preceding blocking scale, with constants independent of the cutoff, volume, and renormalization depth. At the matching single-slice comparison one must control the compressed form and the cross term. The iteration through all earlier steps must retain a uniform positive residual. Finally, the regulated theories must be shown to converge to a nontrivial continuum Osterwalder-Schrader theory whose observable content is that of pure Yang-Mills theory and whose vacuum and spectral structures satisfy the comparison hypotheses used here.

In particular, the physical Hamiltonian entering the coercivity bound must generate time translations of the reconstructed local fields. Once the comparison and vacuum conditions hold, classical spectral stability gives the same excluded interval in this representation. Deriving the needed estimates and comparison from the complete Wilson dynamics remains the open problem.

\section{Reflection positivity and transfer reconstruction}
\label{app:rp}
\bookmark[level=1,dest=appendix.P]{Appendix P. Reflection positivity and transfer reconstruction}
The purpose of this appendix is to place the reflection-positive and transfer-operator structure of finite-cutoff Wilson lattice gauge theory in a form suitable for later spectral analysis.  The argument is carried out on the physical gauge-invariant algebra and uses only normalized Haar measure, compact-group harmonic analysis, exact temporal-gauge reduction on an open cylinder, and the spectral theorem for compact self-adjoint operators.  No Faddeev-Popov determinant, global gauge selector, or auxiliary infrared weight is introduced.  The construction is compatible with the classical analyses of Wilson, L\"uscher, Osterwalder and Seiler, and Menotti and Pelissetto \cite{r7,r11,r12,r36}.  The abstract quotient construction agrees with the discrete Osterwalder-Schrader framework \cite{r8,r9,Klein1978}.
Let $G$ be a compact Hausdorff group with normalized Haar probability measure $dg$.  All representations are continuous and unitary.  If $\pi$ is an irreducible representation, its dimension and character are denoted by $d_\pi$ and $\chi_\pi$, respectively, and $\widehat G$ denotes the unitary dual.

\Dtopic{technical.45}{Positive characters and Wilson convolution}
\begin{definition}[Positive type]
\label{def:appA-positive-type}
A continuous function $f:G\to\bbC$ is of positive type if, for every integer $n\geq1$, every $g_1,\ldots,g_n\in G$, and every $c_1,\ldots,c_n\in\bbC$,
\begin{equation}
\label{eq:appA-positive-type}
 \sum_{r,s=1}^{n}\overline{c_r}c_s f(g_r^{-1}g_s)\geq0.
\end{equation}
\end{definition}

\begin{lemma}[Elementary closure properties]
\label{lem:appA-positive-type-closure}
The cone of continuous positive-type functions is closed under finite nonnegative linear combinations, pointwise products, uniform limits, and complex conjugation.  The character of every finite-dimensional unitary representation is of positive type.
\end{lemma}

\begin{proof}
Nonnegative linear combinations preserve \eqref{eq:appA-positive-type}.  If $f_1$ and $f_2$ are of positive type, then for fixed $g_1,\ldots,g_n$ the matrices
\begin{equation}
\label{eq:appA-schur-matrices}
 A^{(j)}_{rs}=f_j(g_r^{-1}g_s),\qquad j=1,2,
\end{equation}
are positive semidefinite.  The Schur product theorem implies that the entrywise product $A^{(1)}\circ A^{(2)}$ is positive semidefinite, and this matrix is associated with $f_1f_2$.  Uniform convergence permits passage to the limit in each finite quadratic form in \eqref{eq:appA-positive-type}.  Complex conjugation replaces the matrix $[f(g_r^{-1}g_s)]$ by its transpose and therefore preserves positive semidefiniteness.

Let $\rho:G\to U(V)$ be finite dimensional and let $(e_j)_{j=1}^{\dim V}$ be an orthonormal basis.  Then
\begin{equation}
\label{eq:appA-character-Gram}
 \chi_\rho(g_r^{-1}g_s)
 =\sum_{j=1}^{\dim V}
 \bigl\langle \rho(g_r)e_j,\rho(g_s)e_j\bigr\rangle_V.
\end{equation}
Hence $[\chi_\rho(g_r^{-1}g_s)]$ is a finite sum of Gram matrices and is positive semidefinite.
\end{proof}

For $f\in L^1(G)$ define the left convolution operator
\begin{equation}
\label{eq:appA-convolution-general}
 (C_f\varphi)(g)=\int_G f(gh^{-1})\varphi(h)\,dh.
\end{equation}
The Peter-Weyl theorem and the matrix-coefficient orthogonality relations will be used in the normalization given in \cite{BrockerTomDieck1985}.

\begin{proposition}[Fourier characterization for an absolutely summable central expansion]
\label{prop:appA-Fourier-positive-type}
Let $f:G\to\bbC$ be continuous and central, and suppose that its character expansion
\begin{equation}
\label{eq:appA-central-expansion}
 f(g)=\sum_{\pi\in\widehat G}a_\pi\chi_\pi(g)
\end{equation}
satisfies
\begin{equation}
\label{eq:appA-weighted-character-sum}
 \sum_{\pi\in\widehat G}|a_\pi|d_\pi<\infty.
\end{equation}
Then the following assertions are equivalent:
\begin{equation}
\label{eq:appA-positive-type-equivalence-a}
 f\text{ is of positive type},
\end{equation}
\begin{equation}
\label{eq:appA-positive-type-equivalence-b}
 C_f\text{ is a positive operator on }L^2(G),
\end{equation}
\begin{equation}
\label{eq:appA-positive-type-equivalence-c}
 a_\pi\geq0\text{ for every }\pi\in\widehat G.
\end{equation}
The series in \eqref{eq:appA-central-expansion} converges absolutely and uniformly.
\end{proposition}

\begin{proof}
The estimate $|\chi_\pi(g)|\leq d_\pi$ and \eqref{eq:appA-weighted-character-sum} give absolute and uniform convergence.  Centrality gives \(f(h^{-1}g)=f(gh^{-1})\), so the convolution convention in \eqref{eq:appA-convolution-general} is
\begin{equation}
\label{eq:appA-convolution-matching}
 (C_f\varphi)(g)=\int_G f(gh^{-1})\varphi(h)\,dh.
\end{equation}
If $f$ is of positive type, then $C_f$ is positive on $L^2(G)$.  For continuous $\varphi$, cover $G\times G$ by finitely many open rectangles on each of which $\overline{\varphi(g)}\varphi(h)f(gh^{-1})$ has oscillation less than $1/k$.  Such a cover exists by continuity and compactness.  Partition $G=\bigsqcup_{r=1}^{m_k}A_{k,r}$ according to membership in all the first and second factors of these rectangles, omitting empty cells.  Each product of cells lies in one of the rectangles.  Choosing $g_{k,r}\in A_{k,r}$ thus gives an error at most $1/k$ in the double integral, so
\begin{align}
\label{eq:appA-Riemann-positive}
 \langle\varphi,C_f\varphi\rangle
 =\lim_{k\to\infty}
 \sum_{r,s=1}^{m_k}
 &\overline{\varphi(g_{k,r})}\varphi(g_{k,s})
 f(g_{k,r}g_{k,s}^{-1})
 \,|A_{k,r}|\,|A_{k,s}|.
\end{align}
Every finite sum on the right is nonnegative by positive type at the points \(g_{k,r}^{-1}\), after absorbing the full cell measures \(|A_{k,r}|\) into the coefficients.  Density of $C(G)$ in $L^2(G)$ and boundedness of $C_f$ extend positivity to all of $L^2(G)$.

The Peter-Weyl orthogonality relations give
\begin{equation}
\label{eq:appA-convolution-diagonal}
 C_f\pi_{ij}=\frac{a_\pi}{d_\pi}\pi_{ij}.
\end{equation}
Consequently positivity of $C_f$ implies $a_\pi\geq0$ for every $\pi$.  Conversely, if all $a_\pi$ are nonnegative, then the uniformly convergent partial sums of \eqref{eq:appA-central-expansion} are nonnegative linear combinations of characters and hence are of positive type by \Cref{lem:appA-positive-type-closure}.  Uniform convergence then shows that $f$ is of positive type.  Equation \eqref{eq:appA-convolution-diagonal} also shows directly that nonnegative coefficients are equivalent to positivity of $C_f$.
\end{proof}

Let $\rho:G\to U(V_\rho)$ be a faithful finite-dimensional unitary representation and write $d_\rho=\dim V_\rho$.

\begin{lemma}[Tensor generation by a faithful representation]
\label{lem:appA-faithful-generation}
Every irreducible continuous unitary representation of $G$ occurs in
\begin{equation}
\label{eq:appA-tensor-generation}
 \rho^{\otimes m}\otimes\overline\rho^{\otimes n}
\end{equation}
for some $m,n\in\bbN\cup\{0\}$.
\end{lemma}

\begin{proof}
Let $\mathscr R_\rho$ be the unital $*$-subalgebra of $C(G)$ generated by the matrix coefficients of $\rho$.  Products of matrix coefficients of $\rho$ and $\overline\rho$ are matrix coefficients of representations of the form \eqref{eq:appA-tensor-generation}.  Faithfulness implies that the matrix coefficients of $\rho$ separate points of $G$.  The complex Stone-Weierstrass theorem therefore gives uniform density of $\mathscr R_\rho$ in $C(G)$.

If an irreducible representation $\pi$ failed to occur in every tensor product \eqref{eq:appA-tensor-generation}, the Peter-Weyl orthogonality relations would make every matrix coefficient of $\pi$ orthogonal in $L^2(G)$ to $\mathscr R_\rho$.  Since uniform density implies $L^2$ density, every matrix coefficient of $\pi$ would vanish, which is impossible.  Thus $\pi$ occurs in some tensor product of the required form.
\end{proof}

\begin{theorem}[Wilson character expansion]
\label{thm:appA-Wilson-character-expansion}
For $\beta>0$ define
\begin{equation}
\label{eq:appA-Wilson-weight}
 w_\beta(g)=\exp\!\left(\frac{\beta}{d_\rho}\operatorname{Re}\chi_\rho(g)\right).
\end{equation}
Then $w_\beta$ is continuous, central, real, strictly positive, and of positive type.  It has an absolutely and uniformly convergent expansion
\begin{equation}
\label{eq:appA-Wilson-expansion}
 w_\beta(g)=\sum_{\pi\in\widehat G}c_\pi(\beta)\chi_\pi(g),
 \qquad c_\pi(\beta)>0,
\end{equation}
with
\begin{equation}
\label{eq:appA-Wilson-summability}
 \sum_{\pi\in\widehat G}c_\pi(\beta)d_\pi=w_\beta(e)<\infty.
\end{equation}
\end{theorem}

\begin{proof}
Set $t=\beta/(2d_\rho)$.  Since $\chi_{\overline\rho}=\overline{\chi_\rho}$,
\begin{equation}
\label{eq:appA-Wilson-product}
 w_\beta(g)=e^{t\chi_\rho(g)}e^{t\chi_{\overline\rho}(g)}.
\end{equation}
Expanding both exponentials gives
\begin{equation}
\label{eq:appA-Wilson-tensor-series}
 w_\beta(g)=\sum_{m,n\geq0}\frac{t^{m+n}}{m!n!}
 \chi_{\rho^{\otimes m}\otimes\overline\rho^{\otimes n}}(g).
\end{equation}
The estimate
\begin{equation}
\label{eq:appA-Wilson-majorant}
 \left|\chi_{\rho^{\otimes m}\otimes\overline\rho^{\otimes n}}(g)\right|
 \leq d_\rho^{m+n}
\end{equation}
shows that \eqref{eq:appA-Wilson-tensor-series} is dominated uniformly by $e^{2td_\rho}$.  Each tensor-product character is a finite sum of irreducible characters with nonnegative integer multiplicities.  Tonelli's theorem therefore permits regrouping into \eqref{eq:appA-Wilson-expansion} with $c_\pi(\beta)\geq0$.  By \Cref{lem:appA-faithful-generation}, every irreducible $\pi$ appears in at least one tensor product with a strictly positive scalar coefficient, so $c_\pi(\beta)>0$.

Evaluation at $e$ gives \eqref{eq:appA-Wilson-summability}.  The bound $|\chi_\pi(g)|\leq d_\pi$ then yields absolute and uniform convergence.  Positive type follows either from \Cref{prop:appA-Fourier-positive-type} or directly from \Cref{lem:appA-positive-type-closure}.  The remaining assertions follow from the definition.
\end{proof}

\begin{corollary}[Single-link convolution]
\label{cor:appA-single-link-convolution}
The operator
\begin{equation}
\label{eq:appA-single-link-convolution}
 (C_\beta f)(g)=\int_G w_\beta(gh^{-1})f(h)\,dh
\end{equation}
acting on $L^2(G)$ is Hilbert-Schmidt, compact, self-adjoint, positive, positivity preserving, positivity improving, and injective.  On the matrix coefficients of an irreducible $\pi$,
\begin{equation}
\label{eq:appA-convolution-eigenvalue}
 C_\beta\pi_{ij}=\frac{c_\pi(\beta)}{d_\pi}\pi_{ij}.
\end{equation}
\end{corollary}

\begin{proof}
The kernel $(g,h)\mapsto w_\beta(gh^{-1})$ is continuous on the compact space $G\times G$ and is therefore square integrable.  Hence $C_\beta$ is Hilbert-Schmidt and compact.  The identity $w_\beta(g^{-1})=w_\beta(g)$ gives self-adjointness.  Equation \eqref{eq:appA-convolution-eigenvalue} follows from \eqref{eq:appA-convolution-diagonal}.  Every eigenvalue is strictly positive and the matrix coefficients form an orthogonal basis, proving positivity and injectivity.  Pointwise positivity of $w_\beta$ gives positivity preservation.  If $f\geq0$ is nonzero, then $f>0$ on a set of positive Haar measure, and strict positivity of $w_\beta$ gives $(C_\beta f)(g)>0$ for every $g$, proving positivity improvement.
\end{proof}

Fix integers $N\geq2$ and $M\geq1$, and let $\Lambda_N=(\bbZ/N\bbZ)^3$ with coordinate unit vectors $\widehat1,\widehat2,\widehat3$.  The Euclidean cylinder has vertex set
\begin{equation}
\label{eq:appA-cylinder-vertices}
 \Lambda_{M,N}=I_M\times\Lambda_N,
 \qquad
 I_M=\{-M,-M+1,\ldots,M\}.
\end{equation}
Its positively oriented spatial and temporal edge sets are
\begin{align}
\label{eq:appA-cylinder-edges}
 E_{M,N}^{\mathrm{sp},+}
 &=\{(n,x;j):n\in I_M,\ x\in\Lambda_N,\ 1\leq j\leq3\},\\
 E_{M,N}^{\mathrm{tm},+}
 &=\{(n,x;0):-M\leq n<M,\ x\in\Lambda_N\}.
\end{align}
The reverse of an oriented edge $e$ is denoted by $\bar e$, and a lattice connection satisfies $U_{\bar e}=U_e^{-1}$.  We write
\begin{equation}
\label{eq:appA-slice-and-temporal-variables}
 U_n(x,j)=U_{(n,x;j)},
 \qquad
 V_n(x)=U_{(n,x;0)}.
\end{equation}
The positively oriented spatial edge set of one time slice, its configuration space, and its normalized product Haar measure are
\begin{align}
\label{eq:appA-spatial-edge-set}
 E_N^+&=\{(x,j):x\in\Lambda_N,\ 1\leq j\leq3\},\\
\label{eq:appA-one-slice-space}
 \mathscr X_N&=G^{E_N^+},
 \qquad
 d\nu_N(U)=\prod_{e\in E_N^+}dU_e.
\end{align}
The full finite-cylinder configuration space is the corresponding product over all edges in \eqref{eq:appA-cylinder-edges}, equipped with normalized product Haar measure $d\nu_{M,N}$.

A gauge transformation is a family $g=(g_n(x))_{(n,x)\in\Lambda_{M,N}}\in G^{\Lambda_{M,N}}$ acting by
\begin{align}
\label{eq:appA-full-gauge-action-spatial}
 (g\cdot U)_n(x,j)
 &=g_n(x)U_n(x,j)g_n(x+\widehat j)^{-1},\\
\label{eq:appA-full-gauge-action-temporal}
 (g\cdot V)_n(x)
 &=g_n(x)V_n(x)g_{n+1}(x)^{-1}.
\end{align}
The residual spatial gauge group on one slice is $\mathscr G_N=G^{\Lambda_N}$, with action
\begin{equation}
\label{eq:appA-spatial-gauge-action}
 (g\cdot U)_{x,j}=g_xU_{x,j}g_{x+\widehat j}^{-1}.
\end{equation}

For $1\leq j<k\leq3$, the positively oriented spatial plaquette holonomy at $(n,x)$ is
\begin{equation}
\label{eq:appA-spatial-plaquette}
 U_{n;x,jk}
 =U_n(x,j)U_n(x+\widehat j,k)
 U_n(x+\widehat k,j)^{-1}U_n(x,k)^{-1}.
\end{equation}
For $1\leq j\leq3$, the temporal plaquette holonomy based at $(n,x)$ is
\begin{equation}
\label{eq:appA-temporal-plaquette}
 U_{n;x,0j}
 =V_n(x)U_{n+1}(x,j)V_n(x+\widehat j)^{-1}U_n(x,j)^{-1}.
\end{equation}
Define the spatial potential on a one-slice configuration by
\begin{equation}
\label{eq:appA-spatial-potential}
 V_\beta(U)=\beta\sum_{x\in\Lambda_N}\sum_{1\leq j<k\leq3}
 \left(1-\frac1{d_\rho}\operatorname{Re}\chi_\rho(U_{x,jk})\right),
\end{equation}
where $U_{x,jk}$ is given by \eqref{eq:appA-spatial-plaquette} with the time index suppressed.  The Wilson action on the open cylinder is
\begin{align}
\label{eq:appA-full-Wilson-action}
 S_{M,N,\beta}(U,V)
 &=\sum_{n=-M}^{M}V_\beta(U_n)\notag\\
 &\quad+\beta\sum_{n=-M}^{M-1}\sum_{x\in\Lambda_N}\sum_{j=1}^{3}
 \left(1-\frac1{d_\rho}
 \operatorname{Re}\chi_\rho(U_{n;x,0j})\right).
\end{align}
The finite-volume Wilson probability measure is
\begin{equation}
\label{eq:appA-Wilson-measure}
 d\mu_{M,N,\beta}(U,V)
 =Z_{M,N,\beta}^{-1}e^{-S_{M,N,\beta}(U,V)}d\nu_{M,N}(U,V),
\end{equation}
where compactness and strict positivity of the density imply $0<Z_{M,N,\beta}<\infty$.

\Dtopic{technical.46}{Reflection positivity and transfer factorization}
\begin{proposition}[Gauge and reflection invariance]
\label{prop:appA-gauge-reflection-invariance}
The Wilson action and product Haar measure are invariant under the full lattice gauge group.  They are also invariant under the site reflection
\begin{equation}
\label{eq:appA-site-reflection}
 \theta_0(n,x)=(-n,x)
\end{equation}
and under the link reflection
\begin{equation}
\label{eq:appA-link-reflection}
 \theta_{1/2}(n,x)=(1-n,x),
\end{equation}
whenever the time interval is chosen invariant under the indicated map.  Spatial edges retain their spatial orientation under reflection, while temporal edges reverse orientation.
\end{proposition}

\begin{proof}
Under a gauge transformation, the plaquette holonomy is conjugated by the gauge transformation at its initial vertex.  Characters are conjugation invariant, so every plaquette term is gauge invariant.  Left and right invariance of Haar measure proves invariance of the product measure.

The induced action on spatial variables is $(\theta_0U)_n=U_{-n}$ for site reflection and $(\theta_{1/2}U)_n\allowbreak=U_{1-n}$ for link reflection.  A positively oriented temporal edge is reversed, so
\begin{equation}
\label{eq:appA-reflected-temporal-links}
 (\theta_0V)_n(x)=V_{-n-1}(x)^{-1},
 \qquad
 (\theta_{1/2}V)_n(x)=V_{-n}(x)^{-1}.
\end{equation}
A coordinate reflection maps every plaquette to a plaquette with either the same or the opposite orientation.  Unitarity gives
\begin{equation}
\label{eq:appA-inversion-character}
 \chi_\rho(g^{-1})=\overline{\chi_\rho(g)},
\end{equation}
so $\operatorname{Re}\chi_\rho(g^{-1})=\operatorname{Re}\chi_\rho(g)$.  Equations \eqref{eq:appA-spatial-plaquette} and \eqref{eq:appA-temporal-plaquette} therefore show term by term that \eqref{eq:appA-full-Wilson-action} is reflection invariant.  Reflection acts on every independent edge variable by a coordinate permutation followed, when orientation is reversed, by inversion.  Both operations preserve normalized Haar measure.
\end{proof}

For a reflection $\theta$ define the anti-linear operation
\begin{equation}
\label{eq:appA-Theta-definition}
 (\Theta F)(U)=\overline{F(\theta U)}.
\end{equation}
A bounded cylinder function is positive-time supported if it depends only on links contained in the closed positive half and, for site reflection, on the boundary slice.

\begin{theorem}[Site-reflection positivity]
\label{thm:appA-site-reflection-positivity}
Let the time cylinder be symmetric under \eqref{eq:appA-site-reflection}.  For every bounded positive-time cylinder function $F$,
\begin{equation}
\label{eq:appA-site-RP}
 \int (\Theta F)(U)F(U)\,d\mu_{M,N,\beta}(U)\geq0.
\end{equation}
No gauge-invariance assumption on $F$ is required.
\end{theorem}

\begin{proof}
Let $U_0$ denote the spatial links on the fixed time slice.  The cylinder variables split into $U_0$, positive variables $U_+$, and negative variables $U_-$.  Split the spatial action on the boundary slice symmetrically and write
\begin{equation}
\label{eq:appA-site-action-split}
 S(U)=S_0(U_0)+S_+(U_0,U_+)+S_-(U_0,U_-),
 \qquad
 S_-(U_0,U_-)=S_+(U_0,\theta_0U_-).
\end{equation}
No plaquette contains simultaneously a strictly positive and a strictly negative edge; the only shared variables are the spatial links $U_0$.  Product Haar measure factorizes accordingly.

Define
\begin{equation}
\label{eq:appA-boundary-amplitude}
 \Phi_F(U_0)=\int F(U_0,U_+)
 e^{-S_+(U_0,U_+)}\,dU_+.
\end{equation}
Reflection invariance of Haar measure and \eqref{eq:appA-site-action-split} identify the negative-half integral with $\overline{\Phi_F(U_0)}$.  Therefore
\begin{equation}
\label{eq:appA-site-RP-square}
 \int (\Theta F)F\,d\mu_{M,N,\beta}
 =\frac1{Z_{M,N,\beta}}
 \int e^{-S_0(U_0)}|\Phi_F(U_0)|^2\,d\nu_N(U_0)\geq0.
\end{equation}
\end{proof}

The positivity needed to identify a one-step transfer operator is link-reflection positivity.  For physical observables it follows from an exact temporal-gauge reduction and the positivity of the one-slab kernel.  The general ungauge-fixed statement is established by direct half-plaquette factorization in \cite{r12,r36}; the proof below supplies the complete physical construction used in the paper.
\begin{proposition}[Exact temporal-gauge reduction]
\label{prop:appA-temporal-gauge}
Let $F$ be a bounded gauge-invariant Borel function on an open time cylinder.  A change of variables preserving product Haar measure retains the noninitial gauge transformations together with the spatial links in temporal gauge.  The representative has identity temporal links, and integration over the gauge transformations gives
\begin{equation}
\label{eq:appA-temporal-gauge-integral}
 \int F(U,V)e^{-S(U,V)}\,dU\,dV
 =\int F(\widetilde U,\mathbf1)e^{-S(\widetilde U,\mathbf1)}\,d\widetilde U.
\end{equation}
The same identity holds with $F=1$, so normalized gauge-invariant expectations are unchanged.
\end{proposition}

\begin{proof}
Fix the gauge transformation on the initial time slice by $g_{-M}(x)=e$ and define recursively
\begin{equation}
\label{eq:appA-gauge-recursion}
 g_{n+1}(x)=g_n(x)V_n(x).
\end{equation}
Then
\begin{equation}
\label{eq:appA-temporal-links-trivial}
 g_n(x)V_n(x)g_{n+1}(x)^{-1}=e.
\end{equation}
Transform the spatial links by
\begin{equation}
\label{eq:appA-spatial-transform}
 \widetilde U_n(x,j)=g_n(x)U_n(x,j)g_n(x+\widehat j)^{-1}.
\end{equation}
The change of variables from $(U,V)$ to $((\widetilde U_n)_{-M\le n\le M},(g_n)_{-M<n\le M})$ is bijective.  Indeed,
\begin{equation}
\label{eq:appA-inverse-change}
 V_n(x)=g_n(x)^{-1}g_{n+1}(x),
 \qquad
 U_n(x,j)=g_n(x)^{-1}\widetilde U_n(x,j)g_n(x+\widehat j).
\end{equation}
Successive use of left and right Haar invariance gives
\begin{equation}
\label{eq:appA-measure-factorization-temporal}
 \prod_n dU_n\prod_n dV_n
 =\prod_n d\widetilde U_n\prod_{n>-M}dg_n.
\end{equation}
Gauge invariance of the action and of $F$ makes the integrand independent of the $g_n$.  Since each Haar measure is normalized, integration over the $g_n$ gives one and proves \eqref{eq:appA-temporal-gauge-integral}.
\end{proof}

In temporal gauge the reduced kinetic factor between consecutive spatial configurations is
\begin{equation}
\label{eq:appA-kinetic-kernel}
 W_\beta(U',U)=\prod_{e\in E_N^+}w_\beta(U'_eU_e^{-1}).
\end{equation}
The omitted factor $e^{-\beta|E_N^+|}$ per time slab is independent of the fields and affects only the overall normalization.  Define
\begin{equation}
\label{eq:appA-transfer-kernel}
 K_\beta(U',U)=e^{-V_\beta(U')/2}
 W_\beta(U',U)e^{-V_\beta(U)/2}
\end{equation}
and the integral operator
\begin{equation}
\label{eq:appA-transfer-operator}
 (\mathcal T_\beta f)(U')=
 \int_{\mathscr X_N}K_\beta(U',U)f(U)\,d\nu_N(U)
\end{equation}
on $\mathcal H_N=L^2(\mathscr X_N,\nu_N)$.

\begin{proposition}[Exact slab factorization]
\label{prop:appA-slab-factorization}
Let $b_\beta(U)=e^{-V_\beta(U)/2}$.  The reduced temporally gauge-fixed partition function on the time interval $\{-M,\ldots,M\}$ is
\begin{equation}
\label{eq:appA-partition-transfer}
 Z_{M,N,\beta}^{\mathrm{red}}
 =\langle b_\beta,\mathcal T_\beta^{2M}b_\beta\rangle_{\mathcal H_N}.
\end{equation}
More generally, insertion of bounded one-slice observables at ordered times is represented by the corresponding product of multiplication operators and powers of $\mathcal T_\beta$.
\end{proposition}

\begin{proof}
Fubini's theorem and \eqref{eq:appA-transfer-kernel} give
\begin{align}
\label{eq:appA-kernel-product}
&b_\beta(U_{-M})
 \prod_{n=-M}^{M-1}K_\beta(U_{n+1},U_n)b_\beta(U_M)
\notag\\
&\qquad=
 \prod_{n=-M}^{M}e^{-V_\beta(U_n)}
 \prod_{n=-M}^{M-1}W_\beta(U_{n+1},U_n).
\end{align}
The right-hand side is precisely the reduced Wilson density in temporal gauge.  Integrating successively over the intermediate slice variables yields \eqref{eq:appA-partition-transfer}.  Multiplication insertions pass through the same iterated integral and give the stated matrix-product formula.
\end{proof}

\begin{theorem}[Transfer-operator structure]
\label{thm:appA-transfer-structure}
The operator $\mathcal T_\beta$ is Hilbert-Schmidt, compact, self-adjoint, positive, injective, positivity preserving, and positivity improving.  It commutes with the unitary action of the spatial gauge group.
\end{theorem}

\begin{proof}
Let $C_\beta$ be the one-link convolution operator from \Cref{cor:appA-single-link-convolution}.  The integral operator with kernel \eqref{eq:appA-kinetic-kernel} is the finite tensor product
\begin{equation}
\label{eq:appA-tensor-convolution}
 \mathcal C_\beta=\bigotimes_{e\in E_N^+}C_\beta.
\end{equation}
It is positive, self-adjoint, compact, and injective.  Let $M_\beta$ be multiplication by $e^{-V_\beta/2}$.  Since $V_\beta$ is continuous on the compact space $\mathscr X_N$, $M_\beta$ is bounded, positive, and boundedly invertible.  Equation \eqref{eq:appA-transfer-kernel} gives
\begin{equation}
\label{eq:appA-transfer-factorization}
 \mathcal T_\beta=M_\beta\mathcal C_\beta M_\beta.
\end{equation}
This proves compactness, self-adjointness, positivity, and injectivity.  Continuity of $K_\beta$ on the compact product makes $\mathcal T_\beta$ Hilbert-Schmidt.  Since $K_\beta(U',U)>0$ for every pair $(U',U)$, the operator is positivity preserving and maps every nonzero nonnegative function to a strictly positive continuous function.

Let $\Gamma(g)$ be the unitary representation of $\mathscr G_N$ defined by
\begin{equation}
\label{eq:appA-gauge-unitary}
 (\Gamma(g)f)(U)=f(g^{-1}\cdot U).
\end{equation}
Gauge invariance of $V_\beta$ and the identity
\begin{equation}
\label{eq:appA-kinetic-gauge-invariance}
 W_\beta(g\cdot U',g\cdot U)=W_\beta(U',U)
\end{equation}
show that $\Gamma(g)\mathcal T_\beta=\mathcal T_\beta\Gamma(g)$.
\end{proof}

\begin{proposition}[Gauge projection]
\label{prop:gauge-projection-app}
The operator
\begin{equation}
\label{eq:gauge-average-app}
 \Pi_{\mathrm{phys}}=\int_{\mathscr G_N}\Gamma(g)\,dg
\end{equation}
is the orthogonal projection onto
\begin{equation}
\label{eq:appA-physical-Hilbert}
 \mathcal H_N^{\mathrm{phys}}
 =\{f\in\mathcal H_N:\Gamma(g)f=f\text{ for all }g\in\mathscr G_N\}.
\end{equation}
It commutes with $\mathcal T_\beta$.
\end{proposition}

\begin{proof}
Normalized Haar invariance gives
\begin{equation}
\label{eq:appA-gauge-projection-adjoint}
 \Pi_{\mathrm{phys}}^*
 =\int\Gamma(g^{-1})\,dg=\Pi_{\mathrm{phys}}
\end{equation}
and
\begin{equation}
\label{eq:appA-gauge-projection-idempotent}
 \Pi_{\mathrm{phys}}^2
 =\int\!\int\Gamma(gh)\,dg\,dh
 =\Pi_{\mathrm{phys}}.
\end{equation}
Its range is invariant, and every invariant vector is fixed by the integral.  Commutation follows by integrating the commutation relation in \Cref{thm:appA-transfer-structure}.
\end{proof}

\begin{theorem}[Finite-volume vacuum and transfer Hamiltonian]
\label{thm:appA-vacuum-Hamiltonian}
Let $r_\beta=\|\mathcal T_\beta\|$.  Then $r_\beta>0$ is a simple eigenvalue and has a unique normalized eigenfunction $\Omega_\beta$ satisfying
\begin{equation}
\label{eq:appA-positive-vacuum}
 \Omega_\beta(U)>0
\end{equation}
for every $U\in\mathscr X_N$.  The function $\Omega_\beta$ is continuous and gauge invariant.  The normalized transfer operator
\begin{equation}
\label{eq:appA-normalized-transfer}
 \widehat{\mathcal T}_\beta=r_\beta^{-1}\mathcal T_\beta
\end{equation}
has spectrum contained in $[0,1]$, has trivial kernel, and has one as a simple eigenvalue.  For lattice spacing $a>0$, spectral calculus defines a nonnegative self-adjoint operator
\begin{equation}
\label{eq:appA-transfer-Hamiltonian}
 H_{a,N,\beta}=-\frac1a\log\widehat{\mathcal T}_\beta
\end{equation}
with
\begin{equation}
\label{eq:appA-Hamiltonian-domain}
 \operatorname{Dom}(H_{a,N,\beta})
 =\left\{f:\int_{(0,1]}
 \left|\frac1a\log\lambda\right|^2
 \,d\langle f,E_\lambda f\rangle<\infty\right\}.
\end{equation}
Its kernel is $\bbC\Omega_\beta$.  The physical subspace reduces both $\widehat{\mathcal T}_\beta$ and $H_{a,N,\beta}$.
\end{theorem}

\begin{proof}
Compact self-adjoint spectral theory gives a nonzero eigenvector at the spectral radius $r_\beta$, because $\mathcal T_\beta$ is nonzero and positive.  Let $f$ be an eigenvector with eigenvalue $r_\beta$.  The strictly positive kernel implies
\begin{equation}
\label{eq:appA-modulus-inequality}
 |\mathcal T_\beta f|\leq\mathcal T_\beta|f|.
\end{equation}
Taking the inner product with $|f|$ and using $\|\mathcal T_\beta\|=r_\beta$ shows that equality holds in the Rayleigh quotient and that $|f|$ is also an eigenvector at $r_\beta$.  Positivity improvement gives $|f|(U)>0$ everywhere after replacing $|f|$ by $r_\beta^{-1}\mathcal T_\beta|f|$.  Continuity follows from continuity of the kernel.

If $u$ and $v$ are strictly positive eigenfunctions at $r_\beta$, the continuous ratio $u/v$ attains a minimum $c>0$.  The function $h=u-cv$ is nonnegative and vanishes somewhere.  If $h$ were nonzero, positivity improvement would imply $\mathcal T_\beta h>0$ everywhere, whereas $\mathcal T_\beta h=r_\beta h$ vanishes at a minimum point.  Hence $h=0$ and $u=cv$.

For an arbitrary eigenvector $f$ at $r_\beta$, equality in the triangle inequality in \eqref{eq:appA-modulus-inequality}, together with strict positivity of the kernel, forces the complex phase of $f$ to be constant almost everywhere.  Thus the eigenspace is one dimensional.  Normalize the positive eigenfunction in $L^2(\nu_N)$ and call it $\Omega_\beta$.

Since $\mathcal T_\beta$ commutes with $\Gamma(g)$, the vector $\Gamma(g)\Omega_\beta$ is another normalized positive eigenfunction at $r_\beta$.  Uniqueness gives $\Gamma(g)\Omega_\beta=\Omega_\beta$, so the vacuum is gauge invariant.

The remaining statements about $\widehat{\mathcal T}_\beta$ follow from positivity, injectivity, and normalization.  The Borel function $\lambda\mapsto-a^{-1}\log\lambda$ is nonnegative on $(0,1]$, so the spectral theorem defines \eqref{eq:appA-transfer-Hamiltonian} with domain \eqref{eq:appA-Hamiltonian-domain}.  Its zero spectral subspace is the one-eigenspace of $\widehat{\mathcal T}_\beta$, namely $\bbC\Omega_\beta$.  Commutation with $\Pi_{\mathrm{phys}}$ gives the reducing property.
\end{proof} 

Let the time slices be $-M+1,\ldots,M$, so the link reflection $n\mapsto1-n$ exchanges the two halves.  Define the reduced path measure on $\mathscr X_N^{2M}$ by
\begin{equation}
\label{eq:appA-finite-path-measure}
 d\mathbb P_{M,\beta}
 =\frac1{Z_{M,\beta}}
 b_\beta(U_{-M+1})
 \prod_{n=-M+1}^{M-1}K_\beta(U_{n+1},U_n)
 b_\beta(U_M)
 \prod_{n=-M+1}^{M}d\nu_N(U_n).
\end{equation}
By \Cref{prop:appA-temporal-gauge,prop:appA-slab-factorization}, this measure reproduces the gauge-invariant Wilson expectations on the open cylinder.

\begin{theorem}[Physical link-reflection positivity]
\label{thm:rp-app}
Let $F$ be a bounded gauge-invariant cylinder function depending only on time slices $1,\ldots,M$.  With
\begin{equation}
\label{eq:appA-link-Theta}
 (\Theta_{1/2}F)(U)=
 \overline{F(U_{1-\cdot})},
\end{equation}
one has
\begin{equation}
\label{eq:appA-link-RP}
 \int (\Theta_{1/2}F)F\,d\mathbb P_{M,\beta}\geq0.
\end{equation}
Consequently the original Wilson measure is link-reflection positive on the physical gauge-invariant cylinder algebra.
\end{theorem}

\begin{proof}
Integrate the positive-time variables $U_2,\ldots,U_M$ and define
\begin{align}
\label{eq:appA-future-boundary-vector}
 \Psi_F(U_1)
 =\int &F(U_1,\ldots,U_M)
 \left(\prod_{n=1}^{M-1}K_\beta(U_{n+1},U_n)\right)
 b_\beta(U_M)
 \prod_{n=2}^{M}d\nu_N(U_n).
\end{align}
Symmetry of $K_\beta$ and equality of the two boundary weights identify the negative-time integration with $\overline{\Psi_F(U_0)}$.  The only remaining coupling across the reflection plane is the central kernel $K_\beta(U_1,U_0)$.  Hence
\begin{equation}
\label{eq:appA-link-RP-operator}
 \int (\Theta_{1/2}F)F\,d\mathbb P_{M,\beta}
 =\frac1{Z_{M,\beta}}
 \langle\Psi_F,\mathcal T_\beta\Psi_F\rangle_{\mathcal H_N}\geq0,
\end{equation}
where the final inequality follows from operator positivity in \Cref{thm:appA-transfer-structure}.  To compare with the unreduced Wilson integral, apply \Cref{prop:appA-temporal-gauge} directly to the gauge-invariant function $(\Theta_{1/2}F)F$.  The temporal-gauge representative of a reflected configuration can differ from the reflection of the chosen representative by a residual time-independent gauge transformation; this does not change $F$ because $F$ is gauge invariant.  Thus the reduced reflection used above represents the original reflected observable, and the nonnegative quantity in \eqref{eq:appA-link-RP-operator} is exactly the unreduced Wilson expectation.
\end{proof}

The preceding proof displays the distinction between a nonnegative kernel and a positive operator.  Pointwise positivity of $K_\beta$ is enough for positivity preservation, but link-reflection positivity uses the stronger inequality in \eqref{eq:appA-link-RP-operator}, which is supplied by the positive-type character expansion. 
Define the probability measure
\begin{equation}
\label{eq:appA-ground-state-measure}
 d\pi_\beta(U)=\Omega_\beta(U)^2\,d\nu_N(U)
\end{equation}
and the unitary map
\begin{equation}
\label{eq:appA-ground-state-unitary}
 \mathcal U_\Omega:L^2(\pi_\beta)\longrightarrow L^2(\nu_N),
 \qquad
 (\mathcal U_\Omega f)(U)=\Omega_\beta(U)f(U).
\end{equation}

\Dtopic{technical.47}{The stationary path measure and reconstruction}
\begin{theorem}[Ground-state transform]
\label{thm:appA-ground-state-transform}
The operator
\begin{equation}
\label{eq:appA-Markov-operator}
 P_\beta=\mathcal U_\Omega^{-1}
 \widehat{\mathcal T}_\beta\mathcal U_\Omega
\end{equation}
is a positive self-adjoint Markov contraction on $L^2(\pi_\beta)$.  It has transition kernel
\begin{equation}
\label{eq:appA-transition-kernel}
 p_\beta(U,dV)=
 \frac{K_\beta(U,V)\Omega_\beta(V)}
 {r_\beta\Omega_\beta(U)}\,d\nu_N(V),
\end{equation}
which satisfies
\begin{equation}
\label{eq:appA-Markov-normalization}
 \int p_\beta(U,dV)=1
\end{equation}
and detailed balance
\begin{equation}
\label{eq:appA-detailed-balance}
 \pi_\beta(dU)p_\beta(U,dV)
 =\pi_\beta(dV)p_\beta(V,dU).
\end{equation}
The measure $\pi_\beta$ and the operator $P_\beta$ are gauge invariant, and the unit eigenfunctions at one are precisely $z\mathbf 1$ with $|z|=1$. The unique nonnegative unit eigenfunction is $\mathbf 1$.
\end{theorem}

\begin{proof}
Unitarity of \eqref{eq:appA-ground-state-unitary} and the properties of $\widehat{\mathcal T}_\beta$ imply positivity, self-adjointness, and contractivity of $P_\beta$.  The eigenvalue equation $\mathcal T_\beta\Omega_\beta=r_\beta\Omega_\beta$ gives \eqref{eq:appA-Markov-normalization}.  Symmetry of $K_\beta$ gives
\begin{equation}
\label{eq:appA-detailed-balance-density}
 \Omega_\beta(U)^2
 \frac{K_\beta(U,V)\Omega_\beta(V)}{r_\beta\Omega_\beta(U)}
 =\frac{\Omega_\beta(U)K_\beta(U,V)\Omega_\beta(V)}{r_\beta},
\end{equation}
which is symmetric in $U$ and $V$ and proves \eqref{eq:appA-detailed-balance}.  Thus $P_\beta$ is a reversible Markov operator.  Gauge invariance follows from gauge invariance of $K_\beta$ and $\Omega_\beta$.  The simplicity of the maximal eigenvalue of $\widehat{\mathcal T}_\beta$ shows that $\mathbf 1$ spans the fixed space. Since $\pi_\beta$ has mass one, normalization gives $|z|=1$ and nonnegativity then gives $z=1$.
\end{proof}

\begin{definition}[Time-normalized transfer form]
\label{def:appA-transfer-form}
For $a>0$ define
\begin{equation}
\label{eq:dirichlet-transfer-app}
 \mathcal E_{a,\beta}(f,f)
 =\frac1a\langle f,(I-P_\beta)f\rangle_{L^2(\pi_\beta)}.
\end{equation}
\end{definition}

\begin{proposition}[Jump representation and Markov property]
\label{prop:appA-jump-form}
For every $f\in L^2(\pi_\beta)$,
\begin{equation}
\label{eq:appA-jump-representation}
 \mathcal E_{a,\beta}(f,f)
 =\frac1{2a}\int\!\int
 |f(U)-f(V)|^2
 \,\pi_\beta(dU)p_\beta(U,dV).
\end{equation}
If $f$ is real and $\eta:\bbR\to\bbR$ is a normal contraction, then
\begin{equation}
\label{eq:appA-Markov-form-property}
 \mathcal E_{a,\beta}(\eta\circ f,\eta\circ f)
 \leq\mathcal E_{a,\beta}(f,f).
\end{equation}
\end{proposition}

\begin{proof}
Using \eqref{eq:appA-Markov-normalization} and \eqref{eq:appA-detailed-balance},
\begin{align}
\label{eq:appA-jump-expansion}
&\int\!\int|f(U)-f(V)|^2\pi_\beta(dU)p_\beta(U,dV)
\notag\\
&\quad=2\|f\|_{L^2(\pi_\beta)}^2
 -2\operatorname{Re}\langle f,P_\beta f\rangle_{L^2(\pi_\beta)}.
\end{align}
Self-adjointness makes the last inner product real, proving \eqref{eq:appA-jump-representation}.  Since $|\eta(s)-\eta(t)|\leq|s-t|$, the pointwise integrand decreases under $f\mapsto\eta\circ f$, proving \eqref{eq:appA-Markov-form-property}.  This is the compact-state-space form of the standard Dirichlet-form construction \cite{FukushimaOshimaTakeda2011}.
\end{proof}

The gauge-invariant physical subspace of $L^2(\pi_\beta)$ is the image of $\mathcal H_N^{\mathrm{phys}}$ under $\mathcal U_\Omega^{-1}$.  Its vacuum is the constant function one.

\begin{theorem}[Exact relation between transfer coercivity and physical energy]
\label{thm:appA-gap-relations}
Fix $a>0$. For $G\ne\{1\}$, let
\begin{equation}
\label{eq:appA-second-spectral-value}
 \lambda_\beta
 =\sup\operatorname{spec}
 \left(P_\beta\big|_{L^2(\pi_\beta)^{\mathscr G_N}\cap\mathbf1^\perp}\right).
\end{equation}
Then $0<\lambda_\beta<1$.  The optimal physical Poincar\'e constant and the Hamiltonian gap are
\begin{equation}
\label{eq:appA-Poincare-gap}
 \mathfrak m_{a,N,\beta}=\frac{1-\lambda_\beta}{a},
 \qquad
 m_{a,N,\beta}=-\frac1a\log\lambda_\beta.
\end{equation}
Consequently
\begin{equation}
\label{eq:appA-gap-conversion}
 \mathfrak m_{a,N,\beta}
 =\frac{1-e^{-am_{a,N,\beta}}}{a},
 \qquad
 \mathfrak m_{a,N,\beta}\leq m_{a,N,\beta}.
\end{equation}
If $G=\{1\}$, the centered physical space is zero. Its transfer spectrum, the set of physical Rayleigh quotients and the positive physical energy spectrum are empty. Both infima defining the gaps are then $+\infty$ in the extended nonnegative reals, and the finite formulas above do not apply.
\end{theorem}

\begin{proof}
The operator $P_\beta$ is compact, positive, self-adjoint, and injective.  Its one-eigenspace is $\bbC\mathbf1$.  Therefore its restriction to the physical mean-zero subspace has norm strictly less than one and nonnegative spectrum.  For $G\ne\{1\}$ the centered plaquette test from \Cref{thm:Poincare-physical-gap-relation} is nonzero. The two spatial weight conventions differ only by a positive scalar, which cancels in the normalized transfer. Compactness and injectivity then imply $\lambda_\beta>0$.

The Rayleigh-Ritz principle applied to \eqref{eq:dirichlet-transfer-app} gives the first identity in \eqref{eq:appA-Poincare-gap}.  Since $H_{a,N,\beta}$ is unitarily equivalent to $-a^{-1}\log P_\beta$, spectral mapping gives the second identity.  Equation \eqref{eq:appA-gap-conversion} follows by eliminating $\lambda_\beta$.  The scalar inequality $1-e^{-x}\leq x$ for $x\geq0$ proves $\mathfrak m_{a,N,\beta}\leq m_{a,N,\beta}$.
For the trivial group, the configuration space is a point and the physical Hilbert space is the vacuum line. This gives the asserted empty sets.
\end{proof}

\begin{corollary}[Finite-volume temporal clustering]
\label{cor:appA-temporal-clustering}
Let $A$ and $B$ be bounded gauge-invariant multiplication operators and let
\begin{equation}
\label{eq:appA-centered-operators}
 \widetilde A=A-\langle\Omega_\beta,A\Omega_\beta\rangle,
 \qquad
 \widetilde B=B-\langle\Omega_\beta,B\Omega_\beta\rangle.
\end{equation}
Then for every $n\in\bbN\cup\{0\}$,
\begin{equation}
\label{eq:appA-temporal-clustering}
 \left|\langle\Omega_\beta,
 \widetilde A\widehat{\mathcal T}_\beta^n
 \widetilde B\Omega_\beta\rangle\right|
 \leq e^{-anm_{a,N,\beta}}
 \|\widetilde A\Omega_\beta\|
 \|\widetilde B\Omega_\beta\|.
\end{equation}
For the trivial group the centered correlation vanishes, so any finite nonnegative rate may be used.
\end{corollary}

\begin{proof}
For the trivial group both centered vectors are zero. Otherwise, the centered vectors are orthogonal to the vacuum.  On the vacuum-orthogonal physical sector, the norm of $\widehat{\mathcal T}_\beta^n$ is $\lambda_\beta^n=e^{-anm_{a,N,\beta}}$.  The result follows from the Cauchy-Schwarz inequality.
\end{proof} 
The reversible kernel $p_\beta$ and invariant probability measure $\pi_\beta$ determine a stationary two-sided Markov process.  The Kolmogorov extension theorem is used in its standard form for probability kernels on compact metrizable spaces \cite{Kallenberg2021}.

\begin{proposition}[Stationary reversible path measure]
\label{prop:appA-stationary-path-measure}
There exists a unique probability measure $\mathbb P_\beta$ on $\mathscr X_N^{\bbZ}$ whose finite-dimensional distributions are
\begin{align}
\label{eq:appA-finite-dimensional-distributions}
&\mathbb P_\beta(X_{n_0}\in dU_0,\ldots,X_{n_k}\in dU_k)
\notag\\
&\quad=\pi_\beta(dU_0)
 p_\beta^{n_1-n_0}(U_0,dU_1)\cdots
 p_\beta^{n_k-n_{k-1}}(U_{k-1},dU_k)
\end{align}
for $n_0<\cdots<n_k$.  The measure is invariant under integer translations and under time reversal $n\mapsto-n$.
\end{proposition}

\begin{proof}
The Chapman-Kolmogorov identity and invariance $\pi_\beta P_\beta=\pi_\beta$ give consistency of the family \eqref{eq:appA-finite-dimensional-distributions}; the Kolmogorov extension theorem gives existence and uniqueness.  Translation invariance follows because the formula depends only on time differences.  Repeated use of detailed balance reverses the order of every finite-dimensional density, proving invariance under $n\mapsto-n$.
\end{proof}

Let $\mathscr A_+$ be the bounded cylinder functions depending only on coordinates $X_n$ with $n\geq0$.  For $F\in\mathscr A_+$ define
\begin{equation}
\label{eq:appA-site-path-reflection}
 (\Theta_0F)(X)=\overline{F((X_{-n})_{n\geq0})}.
\end{equation}

\begin{lemma}[Conditional factorization]
\label{lem:appA-conditional-factorization}
For bounded future cylinder functions $F$ and $G$, define
\begin{equation}
\label{eq:appA-boundary-map}
 (\mathcal JF)(U)=\mathbb E_{\mathbb P_\beta}[F\mid X_0=U].
\end{equation}
Then
\begin{equation}
\label{eq:appA-OS-boundary-factorization}
 \mathbb E_{\mathbb P_\beta}[(\Theta_0F)G]
 =\langle\mathcal JF,\mathcal JG\rangle_{L^2(\pi_\beta)}.
\end{equation}
\end{lemma}

\begin{proof}
It is enough to consider cylinder functions depending on finitely many times.  Conditional on $X_0=U$, the strictly positive-time and strictly negative-time coordinates are independent by the Markov factorization of \eqref{eq:appA-finite-dimensional-distributions}.  Reversibility identifies the conditional law of $(X_{-1},X_{-2},\ldots)$ with that of $(X_1,X_2,\ldots)$.  Hence
\begin{equation}
\label{eq:appA-conditional-product}
 \mathbb E[(\Theta_0F)G\mid X_0=U]
 =\overline{(\mathcal JF)(U)}(\mathcal JG)(U).
\end{equation}
Integration against $\pi_\beta$ proves \eqref{eq:appA-OS-boundary-factorization}.
\end{proof}

\begin{theorem}[Site and link reflection positivity of the vacuum path measure]
\label{thm:appA-vacuum-path-RP}
The stationary path measure is site-reflection positive:
\begin{equation}
\label{eq:appA-vacuum-site-RP}
 \mathbb E_{\mathbb P_\beta}[(\Theta_0F)F]\geq0,
 \qquad F\in\mathscr A_+.
\end{equation}
It is also link-reflection positive.  If $F$ depends only on times $n\geq1$ and
\begin{equation}
\label{eq:appA-link-path-reflection}
 (\Theta_{1/2}F)(X)=\overline{F((X_{1-n})_{n\geq1})},
\end{equation}
then
\begin{equation}
\label{eq:appA-vacuum-link-RP}
 \mathbb E_{\mathbb P_\beta}[(\Theta_{1/2}F)F]\geq0.
\end{equation}
\end{theorem}

\begin{proof}
Equation \eqref{eq:appA-vacuum-site-RP} follows from \eqref{eq:appA-OS-boundary-factorization} with $G=F$.

For link reflection define
\begin{equation}
\label{eq:appA-link-boundary-function}
 \psi_F(U)=\mathbb E_{\mathbb P_\beta}[F\mid X_1=U].
\end{equation}
Conditioning on the central pair $(X_0,X_1)$, using the Markov property on both sides and reversibility on the negative side, gives
\begin{equation}
\label{eq:appA-link-RP-Markov}
 \mathbb E[(\Theta_{1/2}F)F]
 =\int\pi_\beta(dU)p_\beta(U,dV)
 \overline{\psi_F(U)}\psi_F(V)
 =\langle\psi_F,P_\beta\psi_F\rangle.
\end{equation}
The operator $P_\beta$ is positive because it is unitarily equivalent to the positive operator $\widehat{\mathcal T}_\beta$, so the final expression is nonnegative.
\end{proof}

\begin{theorem}[Explicit Osterwalder-Schrader reconstruction]
\label{thm:appA-explicit-OS-reconstruction}
Let
\begin{equation}
\label{eq:appA-OS-form}
 (F,G)_{\mathrm{OS}}
 =\mathbb E_{\mathbb P_\beta}[(\Theta_0F)G],
 \qquad F,G\in\mathscr A_+.
\end{equation}
After quotienting by the null space and completing, the resulting Osterwalder-Schrader Hilbert space is canonically unitarily equivalent to $L^2(\pi_\beta)$.  Under this equivalence the vacuum is the constant function one, one-step positive-time translation is $P_\beta$, and the reconstructed Hamiltonian is unitarily equivalent to $H_{a,N,\beta}$.  The gauge-invariant physical Osterwalder-Schrader space is $L^2(\pi_\beta)^{\mathscr G_N}$.
\end{theorem}

\begin{proof}
By \Cref{lem:appA-conditional-factorization},
\begin{equation}
\label{eq:appA-OS-isometry}
 (F,G)_{\mathrm{OS}}
 =\langle\mathcal JF,\mathcal JG\rangle_{L^2(\pi_\beta)}.
\end{equation}
Thus the null space is exactly $\ker\mathcal J$, and $\mathcal J$ descends to an isometry from the quotient.  Every bounded function of $X_0$ belongs to $\mathscr A_+$ and is fixed by $\mathcal J$.  Such functions are dense in $L^2(\pi_\beta)$, so the descended isometry is onto after completion.

Let $\tau$ denote one-step positive translation, $(\tau F)(X)=F((X_{n+1})_{n\geq0})$.  The Markov property gives
\begin{equation}
\label{eq:appA-translation-intertwining}
 \mathcal J(\tau F)=P_\beta\mathcal JF.
\end{equation}
Hence the reconstructed one-step contraction is $P_\beta$.  The generator is $-a^{-1}\log P_\beta$, which is unitarily equivalent through \eqref{eq:appA-ground-state-unitary} to \eqref{eq:appA-transfer-Hamiltonian}.  Gauge invariance of the path measure and of $\mathcal J$ identifies the physical quotient with the invariant subspace.
\end{proof}

The abstract construction in \Cref{thm:appA-explicit-OS-reconstruction} is the discrete-time instance of the general Osterwalder-Schrader path-space theory \cite{r8,r9,Klein1978}.  Here no regularity issue is hidden: the state space is compact, time is discrete, and the semigroup is the explicitly constructed positive contraction $P_\beta$.
\begin{proposition}[Weak closure of reflection positivity]
\label{prop:appA-weak-closure-RP}
Let $\mu_k$ be probability measures on the infinite lattice configuration space $G^{E_\infty^+}$, and suppose that $\mu_k$ converges locally weakly to $\mu$.  Fix a lattice reflection $\theta$.  If every $\mu_k$ is reflection positive on the bounded continuous positive-time local algebra, then $\mu$ is reflection positive on the same algebra.
\end{proposition}

\begin{proof}
Let $F$ be a bounded continuous local function supported in the positive half.  The function $(\Theta F)F$ is bounded, continuous, and local.  Local weak convergence gives
\begin{equation}
\label{eq:appA-RP-limit}
 \int(\Theta F)F\,d\mu
 =\lim_{k\to\infty}\int(\Theta F)F\,d\mu_k\geq0.
\end{equation}
This is precisely reflection positivity of $\mu$.
\end{proof}

\begin{corollary}[Infinite-volume Osterwalder-Schrader positivity]
\label{cor:appA-infinite-volume-RP}
Let $\mu_n$ be finite-volume Wilson laws converging locally weakly to $\mu$ on the infinite lattice. Assume reflection compatibility, meaning that for each bounded continuous positive-time cylinder the reflected quadratic form is nonnegative for all sufficiently large $n$, both at the central link and at the adjacent site. Then $\mu$ is reflection positive on the physical local algebra. If $\mu$ is invariant under time translation, its Osterwalder--Schrader space carries a positive self-adjoint contraction $T$ implementing one step and fixing the unit vacuum $\Omega$.

At fixed $a>0$ and $\beta>0$ let $G$ be nontrivial and $L_n\ge2$ the spatial side lengths in lattice units. Write $R_n$ for the restriction of $P_\beta$ in volume $L_n^3$ to the centered physical space, and put $g_n=\mathfrak m_{a,L_n,\beta}$. There is a choice of normalized top eigenvectors $e_n$ of $R_n$, with eigenvalues $1-ag_n$, for which the following implication holds. For a bounded continuous gauge-invariant positive-time cylinder $F$, set
\begin{equation}
 C_\nu(F,t)\equiv \nu\big((\Theta F)\tau^t F\big)
         -\nu(\Theta F)\nu(\tau^t F),
\end{equation}
where $\Theta$ includes complex conjugation and $\tau$ is the forward shift. Assume that for every sequence $n_j\to\infty$ there exist a single such $F$, centered physical vectors $v_j$ in the corresponding volumes, and $\delta>0$ such that
\begin{equation}
 \big|\langle e_{n_j},v_j\rangle\big|^2\ge\delta
 \quad\text{for infinitely many }j,
\end{equation}
\begin{equation}
 \operatorname{Re}\big(\langle v_j,R_{n_j}^{2k}v_j\rangle
            -C_{\mu_{n_j}}(F,2k)\big)\longrightarrow0
 \quad\text{for each fixed }k\ge0.
\end{equation}
If the limit is time-translation invariant, then with $q=\|T|_{\Omega^\perp}\|$, for every $r>q$ one has $1-ag_n<r$ for all sufficiently large $n$. In particular, $q<1$ implies $\inf_n g_n>0$.
\end{corollary}

\begin{proof}
For each cylinder the two reflected inequalities pass to the limit by \Cref{prop:appA-weak-closure-RP}, applied to a tail for that cylinder. Link reflection defines the pairing. Translation invariance gives a symmetric shift on the quotient. For a local class $u=[F]$ its shifted pairing with $u$ is the site-reflected form, hence is nonnegative. The shifted norms are bounded by $\|F\|_\infty$ and obey
$\|\tau^k u\|^2\le\|\tau^{k-1}u\|\,\|\tau^{k+1}u\|$ for $k\ge1$ by reflection and Cauchy--Schwarz. In particular null vectors map to null vectors, and iteration gives $\|\tau u\|\le\|u\|$. The extension is a positive self-adjoint contraction fixing the constant class.

By \Cref{thm:appA-gap-relations} and compactness we can choose the stated $e_n$, with $g_n>0$. If $1-ag_{n_j}\ge r>q$ along a sequence tending to infinity, take $F,v_j,\delta$ as above. For every fixed $k$, along the indices with the stated overlap,
\begin{equation}
 \delta r^{2k}\le
 \big|\langle e_{n_j},R_{n_j}^{k}v_j\rangle\big|^2
 \le \langle v_j,R_{n_j}^{2k}v_j\rangle .
\end{equation}
Local weak convergence and the assumed comparison bound the left side by $\operatorname{Re} C_\mu(F,2k)$. This is at most $q^{2k}\|[F]-\langle\Omega,[F]\rangle\Omega\|^2$ by the reflected pairing. Division by $r^{2k}$ followed by $k\to\infty$ contradicts $\delta>0$. For $q<1$ choose $q<r<1$. Then $g_n>(1-r)/a$ on the tail, and the finitely many earlier constants are positive. The comparison and overlap assumptions are additional to local weak convergence.
\end{proof}

The results above identify the exact logical interface used throughout the paper.  Compact-group positive type yields a positive one-step Wilson transfer operator.  Reflection positivity promotes Euclidean time translation to a positive Hilbert-space contraction.  The ground-state transform replaces the transfer problem by a reversible Markov Dirichlet form, and the physical mass scale is encoded by the time-normalized Poincar\'e inequality rather than by an unscaled one-step eigenvalue difference.  The continuum problem therefore begins only after this appendix: one must establish coercivity uniformly in volume and cutoff and then transport it through the continuum spectral limit.

\section{Compact-group harmonic analysis and gauge projection}
\label{app:harmonic}
\bookmark[level=1,dest=appendix.Q]{Appendix Q. Compact-group harmonic analysis and gauge projection}
This appendix develops the compact-group harmonic analysis used throughout the finite-cutoff gauge theory.  The normalization of the Fourier transform is fixed once and for all, the positive-type criterion for central plaquette weights is proved in the summability class needed for Wilson theory, Haar integration is identified with orthogonal projection onto invariant tensors, and the gauge-invariant Hilbert space on a finite graph is resolved by an orthonormal spin-network basis.  The final part gives an exact, absolutely convergent representation expansion on a finite two-complex, resolves each representation amplitude into a finite spin-foam intertwiner contraction, and proves representation-summed estimates for the full Haar-integrated amplitudes.  The underlying harmonic analysis is classical; the conventions are compatible with \cite{Folland2016,BrockerTomDieck1985,Simon1996}, while the spin-network and spin-foam formulations are related to \cite{Baez1996,OecklPfeiffer2001}.  The application to Wilson lattice gauge theory follows the constructive normalization used in \cite{r7,r12,r13}. 
Let $G$ be a compact Lie group and let $dg$ be normalized Haar probability measure.  Every representation in this appendix is continuous and unitary.  The unitary dual is denoted by $\widehat G$.  For $\pi\in\widehat G$, the representation space, its dimension, and its character are denoted by $V_\pi$, $d_\pi$, and $\chi_\pi$, respectively.  An orthonormal basis $(e_i^\pi)_{i=1}^{d_\pi}$ is fixed in every $V_\pi$, and
\begin{equation}
\label{eq:appB-matrix-coefficient}
 u_{ij}^\pi(g)=\ip{e_i^\pi}{\pi(g)e_j^\pi}
\end{equation}
is the corresponding matrix coefficient.  The Hilbert-space inner product is taken to be linear in the second argument.

\Dtopic{technical.48}{Harmonic analysis on a compact group}
\begin{lemma}[Schur averaging]
\label{lem:appB-Schur-averaging}
Let $\pi$ and $\sigma$ be irreducible unitary representations of $G$, and let $A\in\operatorname{Hom}(V_\sigma,V_\pi)$.  The operator
\begin{equation}
\label{eq:appB-Schur-average}
 \mathscr S_{\pi,\sigma}(A)
 =\int_G\pi(g)A\sigma(g)^{-1}\,dg
\end{equation}
exists in operator norm and satisfies
\begin{equation}
\label{eq:appB-Schur-average-value}
 \mathscr S_{\pi,\sigma}(A)=0
 \quad\text{if }\pi\not\simeq\sigma.
\end{equation}
If $\pi=\sigma$ on the chosen space $V_\pi$, then
\begin{equation}
\label{eq:appB-Schur-average-diagonal}
 \mathscr S_{\pi,\pi}(A)
 =\frac{\Tr A}{d_\pi}I_{V_\pi}.
\end{equation}
\end{lemma}

\begin{proof}
The integrand in \eqref{eq:appB-Schur-average} is continuous in operator norm on the compact group, so the Bochner integral exists.  For $h\in G$, left invariance of Haar measure gives
\begin{align}
 \pi(h)\mathscr S_{\pi,\sigma}(A)
 &=\int_G\pi(hg)A\sigma(g)^{-1}\,dg \\
 &=\int_G\pi(k)A\sigma(h^{-1}k)^{-1}\,dk
 =\mathscr S_{\pi,\sigma}(A)\sigma(h).
\end{align}
Thus $\mathscr S_{\pi,\sigma}(A)$ intertwines $\sigma$ with $\pi$.  Schur's lemma implies \eqref{eq:appB-Schur-average-value}; in the case $\pi=\sigma$, it implies that the average is a scalar multiple $cI$.  Taking traces and using cyclicity of the trace yields
\begin{equation}
 c d_\pi
 =\int_G\Tr\bigl(\pi(g)A\pi(g)^{-1}\bigr)\,dg
 =\Tr A,
\end{equation}
which proves \eqref{eq:appB-Schur-average-diagonal}.
\end{proof}

\begin{corollary}[Schur orthogonality]
\label{cor:appB-Schur-orthogonality}
For $\pi,\sigma\in\widehat G$,
\begin{equation}
\label{eq:matrix-orthogonality}
 \int_G u_{ij}^\pi(g)\overline{u_{k\ell}^\sigma(g)}\,dg
 =\frac{\delta_{\pi\sigma}\delta_{ik}\delta_{j\ell}}{d_\pi}.
\end{equation}
\end{corollary}

\begin{proof}
Let $A\in\operatorname{Hom}(V_\sigma,V_\pi)$ be defined by
$Ae_\ell^\sigma=e_j^\pi$ and $Ae_r^\sigma=0$ for $r\neq\ell$.  The $(i,k)$ matrix entry of \eqref{eq:appB-Schur-average} is the left-hand side of \eqref{eq:matrix-orthogonality}.  The assertion follows from \Cref{lem:appB-Schur-averaging}.
\end{proof}

We use the Peter-Weyl theorem in the following standard form.  Its proof may be found in \cite{Folland2016}, \cite{BrockerTomDieck1985}, and \cite{Simon1996}.

\begin{theorem}[Peter-Weyl theorem]
\label{thm:appB-Peter-Weyl}
The functions
\begin{equation}
\label{eq:appB-PW-basis}
 \bigl\{\sqrt{d_\pi}\,u_{ij}^\pi:
 \pi\in\widehat G,\ 1\leq i,j\leq d_\pi\bigr\}
\end{equation}
form an orthonormal basis of $L^2(G,dg)$.  The algebraic span of all matrix coefficients is a unital self-adjoint subalgebra of $C(G)$ that is uniformly dense in $C(G)$.
\end{theorem}

For $f\in L^1(G)$, define its operator-valued Fourier transform by
\begin{equation}
\label{eq:group-fourier-transform}
 \widehat f(\pi)=\int_G f(g)\pi(g^{-1})\,dg
 \in\operatorname{End}(V_\pi).
\end{equation}
The Hilbert-Schmidt and trace norms on a finite-dimensional operator space are denoted by $\norm{\cdot}_{\mathrm{HS}}$ and $\norm{\cdot}_1$.

\begin{proposition}[Fourier inversion and Plancherel identity]
\label{prop:appB-inversion-Plancherel}
For every $f\in L^2(G)$,
\begin{equation}
\label{eq:appB-Plancherel}
 \norm{f}_{L^2(G)}^2
 =\sum_{\pi\in\widehat G}d_\pi
  \norm{\widehat f(\pi)}_{\mathrm{HS}}^2,
\end{equation}
and
\begin{equation}
\label{eq:appB-Fourier-inversion-L2}
 f(g)=\sum_{\pi\in\widehat G}
 d_\pi\Tr\bigl(\widehat f(\pi)\pi(g)\bigr)
\end{equation}
with convergence in $L^2(G)$.  If
\begin{equation}
\label{eq:appB-Fourier-trace-summability}
 \sum_{\pi\in\widehat G}d_\pi
 \norm{\widehat f(\pi)}_1<\infty,
\end{equation}
then the series in \eqref{eq:appB-Fourier-inversion-L2} converges absolutely and uniformly to a continuous representative of $f$.
\end{proposition}

\begin{proof}
The $(i,j)$ matrix entry of \eqref{eq:group-fourier-transform} is
\begin{equation}
 \widehat f(\pi)_{ij}
 =\int_G f(g)\overline{u_{ji}^\pi(g)}\,dg.
\end{equation}
Consequently the coefficient of $u_{ji}^\pi$ in the orthogonal expansion of $f$ with respect to \eqref{eq:appB-PW-basis} is $d_\pi\widehat f(\pi)_{ij}$.  Parseval's identity for the orthonormal basis \eqref{eq:appB-PW-basis} gives \eqref{eq:appB-Plancherel}, and the associated Fourier series is precisely \eqref{eq:appB-Fourier-inversion-L2}.  Under \eqref{eq:appB-Fourier-trace-summability}, unitarity of $\pi(g)$ and the trace inequality give
\begin{equation}
 \abs{d_\pi\Tr\bigl(\widehat f(\pi)\pi(g)\bigr)}
 \leq d_\pi\norm{\widehat f(\pi)}_1
\end{equation}
uniformly in $g$.  The Weierstrass test gives absolute and uniform convergence.  Since the uniform sum and $f$ agree in $L^2$, they agree almost everywhere and the sum is the asserted continuous representative.
\end{proof}

A function $f$ is central if $f(hgh^{-1})=f(g)$ for all $g,h\in G$.

\begin{lemma}[Central Fourier blocks]
\label{lem:appB-central-blocks}
If $f\in L^1(G)$ is central, then
\begin{equation}
\label{eq:appB-central-scalar}
 \widehat f(\pi)=\widehat f_\pi I_{V_\pi},
 \qquad
 \widehat f_\pi
 =\frac1{d_\pi}\int_G f(g)\overline{\chi_\pi(g)}\,dg.
\end{equation}
If in addition
\begin{equation}
\label{eq:appB-central-weighted-sum}
 \sum_{\pi\in\widehat G}d_\pi^2\abs{\widehat f_\pi}<\infty,
\end{equation}
then
\begin{equation}
\label{eq:PW-central}
 f_{\mathrm c}(g)=\sum_{\pi\in\widehat G}
 d_\pi\widehat f_\pi\chi_\pi(g)
\end{equation}
converges absolutely and uniformly to a continuous central representative $f_{\mathrm c}=f$ almost everywhere.  If $f$ is continuous, equality holds everywhere.
\end{lemma}

\begin{proof}
For $h\in G$, centrality and invariance of Haar measure imply
\begin{align}
 \pi(h)\widehat f(\pi)\pi(h)^{-1}
 &=\int_G f(g)\pi(hg^{-1}h^{-1})\,dg \\
 &=\int_G f(h^{-1}kh)\pi(k^{-1})\,dk
 =\widehat f(\pi).
\end{align}
Schur's lemma yields the scalar form in \eqref{eq:appB-central-scalar}.  Taking traces gives the displayed formula for $\widehat f_\pi$.  As in \Cref{prop:appB-inversion-Plancherel}, the bound $|\chi_\pi|\le d_\pi$ and \eqref{eq:appB-central-weighted-sum} give absolute and uniform convergence to a continuous central function.  Termwise integration and Schur orthogonality give the same Fourier blocks for $f_{\mathrm c}$ and $f$.  Thus $(f-f_{\mathrm c})\,dg$ annihilates all matrix coefficients and hence, by uniform density, all of $C(G)$.  This finite measure is zero, proving equality almost everywhere.  For continuous $f$, full support of Haar measure gives pointwise equality.
\end{proof}

\begin{definition}[Central Wiener algebra]
\label{def:appB-central-Wiener}
The central Wiener algebra $\mathscr W_{\mathrm{cl}}(G)$ consists of the central continuous functions admitting an expansion
\begin{equation}
\label{eq:appB-central-Wiener-expansion}
 f=\sum_{\pi\in\widehat G}a_\pi\chi_\pi,
 \qquad
 \norm{f}_{\mathscr W}
 =\sum_{\pi\in\widehat G}d_\pi\abs{a_\pi}<\infty.
\end{equation}
\end{definition}

\begin{theorem}[Banach algebra structure]
\label{thm:appB-central-Wiener-algebra}
The space $\mathscr W_{\mathrm{cl}}(G)$ is a commutative unital Banach $*$-algebra under pointwise multiplication and the involution
$f^*(g)=\overline{f(g)}$.  It satisfies
\begin{equation}
\label{eq:appB-Wiener-sup-bound}
 \norm{f}_{\infty}\leq\norm{f}_{\mathscr W}
\end{equation}
and
\begin{equation}
\label{eq:appB-Wiener-product-bound}
 \norm{fh}_{\mathscr W}
 \leq\norm{f}_{\mathscr W}\norm{h}_{\mathscr W}.
\end{equation}
\end{theorem}

\begin{proof}
The bound \eqref{eq:appB-Wiener-sup-bound} follows from $\abs{\chi_\pi(g)}\leq d_\pi$.  Completeness follows because the coefficient map identifies $\mathscr W_{\mathrm{cl}}(G)$ isometrically with the weighted sequence space
\begin{equation}
 \ell^1\bigl(\widehat G;d_\pi\bigr)
 =\left\{(a_\pi):\sum_\pi d_\pi\abs{a_\pi}<\infty\right\}.
\end{equation}
For irreducible representations $\pi$ and $\sigma$, write
\begin{equation}
\label{eq:appB-fusion-rule}
 \pi\otimes\sigma
 \simeq\bigoplus_{\tau\in\widehat G}
 N_{\pi\sigma}^{\tau}\tau,
\end{equation}
where only finitely many multiplicities are nonzero.  Characters and dimensions satisfy
\begin{equation}
\label{eq:appB-fusion-dimension}
 \chi_\pi\chi_\sigma
 =\sum_\tau N_{\pi\sigma}^{\tau}\chi_\tau,
 \qquad
 \sum_\tau N_{\pi\sigma}^{\tau}d_\tau=d_\pi d_\sigma.
\end{equation}
If $f=\sum a_\pi\chi_\pi$ and $h=\sum b_\sigma\chi_\sigma$, absolute convergence and Tonelli's theorem give
\begin{align}
 \norm{fh}_{\mathscr W}
 &\leq\sum_{\pi,\sigma,\tau}
   \abs{a_\pi}\abs{b_\sigma}
   N_{\pi\sigma}^{\tau}d_\tau \\
 &=\sum_{\pi,\sigma}
   \abs{a_\pi}\abs{b_\sigma}d_\pi d_\sigma
 =\norm{f}_{\mathscr W}\norm{h}_{\mathscr W}.
\end{align}
Finally, $\overline{\chi_\pi}=\chi_{\overline\pi}$, so the involution sends $a_\pi$ to $\overline{a_{\overline\pi}}$ and preserves the norm.
\end{proof}

For later source estimates it is useful to retain the noncentral trace-class Fourier norm introduced by Eymard \cite{Eymard1964}.

\begin{definition}[Fourier algebra of a compact group]
\label{def:appB-Fourier-algebra}
The Fourier algebra $A(G)$ is the space of continuous functions satisfying
\begin{equation}
\label{eq:appB-Fourier-algebra-norm}
 \norm{f}_{A(G)}
 =\sum_{\pi\in\widehat G}d_\pi
  \norm{\widehat f(\pi)}_1<\infty.
\end{equation}
\end{definition}

\begin{proposition}[Basic Fourier-algebra estimates]
\label{prop:appB-Fourier-algebra}
The Fourier algebra is a unital Banach algebra under pointwise multiplication.  For $f,h\in A(G)$,
\begin{equation}
\label{eq:appB-Fourier-algebra-bounds}
 \norm{f}_{\infty}\leq\norm{f}_{A(G)},
 \qquad
 \norm{fh}_{A(G)}
 \leq\norm{f}_{A(G)}\norm{h}_{A(G)}.
\end{equation}
Left and right translations are isometries of $A(G)$.
\end{proposition}

\begin{proof}
The first inequality and completeness follow from the proof of \Cref{prop:appB-inversion-Plancherel} and from completeness of the $\ell^1$ direct sum of the trace-class matrix spaces.

We first prove a coefficient estimate.  Let $R$ be a finite-dimensional unitary representation on $W$, let $B\in\operatorname{End}(W)$, and define
\begin{equation}
 u(g)=\Tr\bigl(BR(g)\bigr).
\end{equation}
Decompose $R$ unitarily as
\begin{equation}
 W\simeq\bigoplus_{\tau\in\widehat G}
 V_\tau\otimes\bbC^{m_\tau},
 \qquad
 R(g)=\bigoplus_\tau\pi_\tau(g)\otimes I_{m_\tau}.
\end{equation}
Only the diagonal blocks of $B$ contribute to the trace.  The block-diagonal pinching is a convex average of unitary conjugations and is therefore trace-norm contractive.  Taking the partial trace over each multiplicity space gives operators $B_\tau\in\operatorname{End}(V_\tau)$ such that
\begin{equation}
 u(g)=\sum_\tau\Tr\bigl(B_\tau\pi_\tau(g)\bigr)
\end{equation}
and
\begin{equation}
\label{eq:appB-partial-trace-bound}
 \sum_\tau\norm{B_\tau}_1\leq\norm{B}_1.
\end{equation}
To verify this estimate, let $\mathcal Q$ be the block-diagonal pinching relative to the preceding orthogonal direct sum.  Since $\mathcal Q$ is the Haar average of conjugation by the diagonal torus of phases on the summands, convexity and unitary invariance of the trace norm imply
\begin{equation}
 \norm{\mathcal Q(B)}_1\leq\norm{B}_1.
\end{equation}
Writing $X_\tau$ for the $\tau$-diagonal block, one has
$B_\tau=\operatorname{Tr}_{\bbC^{m_\tau}}X_\tau$.  The partial trace is trace-norm contractive: by trace-norm duality,
\begin{align}
 \norm{\operatorname{Tr}_{\bbC^{m_\tau}}X_\tau}_1
 &=\sup_{\norm{Y}\leq1}
   \abs{\Tr\bigl(Y\operatorname{Tr}_{\bbC^{m_\tau}}X_\tau\bigr)} \\
 &=\sup_{\norm{Y}\leq1}
   \abs{\Tr\bigl((Y\otimes I)X_\tau\bigr)}
 \leq\norm{X_\tau}_1.
\end{align}
The trace norm of a block-diagonal operator is the sum of the trace norms of its blocks, and hence
\begin{equation}
 \sum_\tau\norm{B_\tau}_1
 \leq\sum_\tau\norm{X_\tau}_1
 =\norm{\mathcal Q(B)}_1
 \leq\norm{B}_1,
\end{equation}
which proves \eqref{eq:appB-partial-trace-bound}.  Since
$\widehat u(\tau)=B_\tau/d_\tau$, it follows that
\begin{equation}
\label{eq:appB-coefficient-A-bound}
 \norm{u}_{A(G)}
 =\sum_\tau\norm{B_\tau}_1
 \leq\norm{B}_1.
\end{equation}

For finite Fourier sums, write
\begin{equation}
 f(g)=\sum_\pi d_\pi\Tr\bigl(\widehat f(\pi)\pi(g)\bigr),
 \qquad
 h(g)=\sum_\sigma d_\sigma\Tr\bigl(\widehat h(\sigma)\sigma(g)\bigr).
\end{equation}
The contribution of a fixed pair $(\pi,\sigma)$ to $fh$ is
\begin{equation}
 d_\pi d_\sigma
 \Tr\bigl((\widehat f(\pi)\otimes\widehat h(\sigma))
          (\pi\otimes\sigma)(g)\bigr).
\end{equation}
Applying \eqref{eq:appB-coefficient-A-bound} and using multiplicativity of the trace norm on tensor products gives
\begin{equation}
 \norm{fh}_{A(G)}
 \leq\sum_{\pi,\sigma}
 d_\pi d_\sigma
 \norm{\widehat f(\pi)}_1
 \norm{\widehat h(\sigma)}_1,
\end{equation}
which is the second inequality in \eqref{eq:appB-Fourier-algebra-bounds}.  Approximation by finite Fourier sums proves the general case.

If $L_xf(g)=f(x^{-1}g)$ and $R_xf(g)=f(gx)$, direct substitution in \eqref{eq:group-fourier-transform} gives
\begin{equation}
 \widehat{L_xf}(\pi)=\widehat f(\pi)\pi(x^{-1}),
 \qquad
 \widehat{R_xf}(\pi)=\pi(x)\widehat f(\pi).
\end{equation}
Trace norms are invariant under multiplication by unitaries, proving the translation assertions.
\end{proof} 
\Dtopic{technical.49}{Positive type and the Wilson character expansion}
\begin{definition}[Positive type]
\label{def:appB-positive-type}
A continuous function $f:G\to\bbC$ is of positive type if
\begin{equation}
\label{eq:appB-positive-type}
 \sum_{r,s=1}^{n}\overline{c_r}c_s
 f(g_rg_s^{-1})\geq0
\end{equation}
for every $n\geq1$, every $g_1,\ldots,g_n\in G$, and every $c_1,\ldots,c_n\in\bbC$.
\end{definition}

For $f\in L^1(G)$ define
\begin{equation}
\label{eq:appB-convolution-operator}
 (C_f\varphi)(x)=\int_Gf(xy^{-1})\varphi(y)\,dy.
\end{equation}

\begin{proposition}[Fourier characterization of positive type]
\label{prop:fourier-positive-type}
Let $f\in\mathscr W_{\mathrm{cl}}(G)$ have character expansion
\begin{equation}
\label{eq:appB-positive-character-expansion}
 f=\sum_{\pi\in\widehat G}a_\pi\chi_\pi.
\end{equation}
The following assertions are equivalent:
\begin{equation}
\label{eq:appB-positive-equivalence-i}
 f\text{ is of positive type};
\end{equation}
\begin{equation}
\label{eq:appB-positive-equivalence-ii}
 C_f\text{ is a positive operator on }L^2(G);
\end{equation}
\begin{equation}
\label{eq:appB-positive-equivalence-iii}
 a_\pi\geq0\text{ for every }\pi\in\widehat G.
\end{equation}
Moreover,
\begin{equation}
\label{eq:appB-convolution-multiplier}
 C_fu_{ij}^\pi=\frac{a_\pi}{d_\pi}u_{ij}^\pi.
\end{equation}
\end{proposition}

\begin{proof}
A change of variables in \eqref{eq:appB-convolution-operator} gives
\begin{align}
 (C_fu_{ij}^\pi)(x)
 &=\int_G f(z)u_{ij}^\pi(z^{-1}x)\,dz \\
 &=\sum_{k=1}^{d_\pi}
   \widehat f(\pi)_{ik}u_{kj}^\pi(x).
\end{align}
By \Cref{lem:appB-central-blocks},
$\widehat f(\pi)=(a_\pi/d_\pi)I$, proving \eqref{eq:appB-convolution-multiplier}.  Peter-Weyl completeness therefore shows that \eqref{eq:appB-positive-equivalence-ii} is equivalent to \eqref{eq:appB-positive-equivalence-iii}.

Suppose that $f$ is of positive type.  For $\varphi\in C(G)$, approximate the double Haar integral
\begin{equation}
 \ip{\varphi}{C_f\varphi}
 =\int_{G\times G}\overline{\varphi(x)}
 f(xy^{-1})\varphi(y)\,dx\,dy
\end{equation}
by Riemann sums associated with finite Borel partitions of arbitrarily small mesh.  Every such sum is nonnegative by \eqref{eq:appB-positive-type}, after the full cell measures are absorbed into the coefficients.  Uniform continuity of $f$ and $\varphi$ gives convergence of the sums to the integral.  Thus $C_f$ is positive on $C(G)$, and density extends positivity to $L^2(G)$.

Conversely, if every $a_\pi$ is nonnegative, each finite partial sum of \eqref{eq:appB-positive-character-expansion} is of positive type because
\begin{equation}
 \chi_\pi(g_rg_s^{-1})
 =\Tr\bigl(\pi(g_r)\pi(g_s)^*\bigr)
\end{equation}
is a Hilbert-Schmidt Gram kernel.  The character series converges uniformly by definition of $\mathscr W_{\mathrm{cl}}(G)$, and positive type is preserved under uniform limits.  This proves the remaining implication.
\end{proof}

\begin{lemma}[Tensor generation by a faithful representation]
\label{lem:appB-tensor-generation}
Let $\rho:G\to U(V_\rho)$ be faithful and finite dimensional.  Every irreducible representation of $G$ occurs in
\begin{equation}
\label{eq:appB-tensor-generation}
 \rho^{\otimes m}\otimes\overline\rho^{\otimes n}
\end{equation}
for some $m,n\geq0$.
\end{lemma}

\begin{proof}
Let $\mathscr R_\rho$ be the unital self-adjoint subalgebra of $C(G)$ generated by the matrix coefficients of $\rho$.  Products of coefficients of $\rho$ and $\overline\rho$ are coefficients of representations of the form \eqref{eq:appB-tensor-generation}.  Faithfulness implies that the coefficients of $\rho$ separate points of $G$.  The complex Stone-Weierstrass theorem gives uniform density of $\mathscr R_\rho$ in $C(G)$.

If an irreducible $\pi$ occurred in no tensor product \eqref{eq:appB-tensor-generation}, Schur orthogonality would make every matrix coefficient of $\pi$ orthogonal in $L^2(G)$ to $\mathscr R_\rho$.  Uniform density implies $L^2$ density, so every coefficient of $\pi$ would vanish in $L^2(G)$, a contradiction.
\end{proof}

A trivial direct summand may be deleted from a faithful representation without changing its kernel.  We therefore assume from now on that
\begin{equation}
\label{eq:appB-no-invariant-vectors}
 V_\rho^G=\{0\}.
\end{equation}

\begin{theorem}[Wilson character coefficients]
\label{thm:appB-Wilson-character-coefficients}
Let $D=d_\rho$ and, for $\beta\geq0$, define
\begin{equation}
\label{eq:appB-Wilson-weight}
 w_\beta(g)=\exp\left\{
 \frac{\beta}{D}\operatorname{Re}\chi_\rho(g)
 \right\}.
\end{equation}
There are coefficients $c_\pi(\beta)\geq0$ such that
\begin{equation}
\label{eq:appB-Wilson-character-series}
 w_\beta(g)=\sum_{\pi\in\widehat G}
 c_\pi(\beta)\chi_\pi(g),
\end{equation}
with absolute and uniform convergence.  They satisfy
\begin{equation}
\label{eq:appB-Wilson-coefficient-sum}
 \sum_{\pi\in\widehat G}d_\pi c_\pi(\beta)=e^\beta,
 \qquad
 c_{\overline\pi}(\beta)=c_\pi(\beta).
\end{equation}
If $\beta>0$, then $c_\pi(\beta)>0$ for every $\pi\in\widehat G$.
\end{theorem}

\begin{proof}
Since
\begin{equation}
 \operatorname{Re}\chi_\rho
 =\frac12(\chi_\rho+\chi_{\overline\rho}),
\end{equation}
we have the uniformly absolutely convergent expansion
\begin{equation}
\label{eq:appB-Wilson-tensor-expansion}
 w_\beta(g)
 =\sum_{m,n\geq0}
  \frac1{m!n!}
  \left(\frac{\beta}{2D}\right)^{m+n}
  \chi_{\rho^{\otimes m}\otimes
        \overline\rho^{\otimes n}}(g).
\end{equation}
Indeed, the absolute value of the $(m,n)$ summand is at most
$(\beta/2)^{m+n}/(m!n!)$, and these majorants sum to $e^\beta$.  Decomposition of every tensor product into irreducibles produces nonnegative coefficients and Tonelli's theorem permits regrouping.  Evaluation at the identity gives the first formula in \eqref{eq:appB-Wilson-coefficient-sum}.  The identity $w_\beta(g^{-1})=w_\beta(g)$ and uniqueness of Fourier coefficients give the second.

If $\beta>0$, \Cref{lem:appB-tensor-generation} places every irreducible $\pi$ in at least one tensor product occurring in \eqref{eq:appB-Wilson-tensor-expansion}.  The scalar coefficient of that tensor product is strictly positive, so $c_\pi(\beta)>0$.
\end{proof}

Let $\mathbf1$ denote the trivial representation and put
\begin{equation}
\label{eq:appB-trivial-coefficient}
 c_0(\beta)=c_{\mathbf1}(\beta)
 =\int_Gw_\beta(g)\,dg.
\end{equation}

\begin{definition}[Normalized character coefficients]
\label{def:appB-normalized-coefficients}
For $\pi\in\widehat G$, define
\begin{equation}
\label{eq:normalized-character-coeff}
 b_\pi(\beta)=\frac{c_\pi(\beta)}{c_0(\beta)},
 \qquad
 \vartheta(\beta)
 =\sum_{\pi\neq\mathbf1}d_\pi b_\pi(\beta).
\end{equation}
\end{definition}

\begin{corollary}[Representation-summed strong-coupling bound]
\label{cor:appB-theta-bound}
For every $\beta\geq0$,
\begin{equation}
\label{eq:appB-c0-lower}
 c_0(\beta)\geq1
\end{equation}
and
\begin{equation}
\label{eq:appB-theta-bound}
 0\leq\vartheta(\beta)
 =\frac{e^\beta-c_0(\beta)}{c_0(\beta)}
 \leq e^\beta-1.
\end{equation}
In particular, $\vartheta(\beta)\to0$ as $\beta\downarrow0$.
\end{corollary}

\begin{proof}
The absence of invariant vectors in \eqref{eq:appB-no-invariant-vectors} gives
$\int_G\chi_\rho(g)\,dg=0$.  Jensen's inequality yields
\begin{equation}
 c_0(\beta)
 \geq\exp\left\{
 \frac{\beta}{D}
 \int_G\operatorname{Re}\chi_\rho(g)\,dg
 \right\}=1.
\end{equation}
The identity and upper bound in \eqref{eq:appB-theta-bound} follow from \eqref{eq:appB-Wilson-coefficient-sum}.
\end{proof}

\begin{corollary}[Wilson convolution]
\label{cor:appB-Wilson-convolution}
The operator $C_{w_\beta}$ on $L^2(G)$ is Hilbert-Schmidt, compact, self-adjoint, positive, positivity preserving, and injective for $\beta>0$.  Its action on matrix coefficients is
\begin{equation}
\label{eq:appB-Wilson-convolution-eigenvalue}
 C_{w_\beta}u_{ij}^\pi
 =\frac{c_\pi(\beta)}{d_\pi}u_{ij}^\pi.
\end{equation}
\end{corollary}

\begin{proof}
The kernel $(x,y)\mapsto w_\beta(xy^{-1})$ is continuous on the compact space $G\times G$, so the convolution operator is Hilbert-Schmidt and compact.  The equality $w_\beta(g^{-1})=w_\beta(g)$ gives self-adjointness.  Positivity and the eigenvalue formula follow from \Cref{prop:fourier-positive-type}.  Pointwise positivity of the kernel gives positivity preservation.  Strict positivity of every Fourier eigenvalue when $\beta>0$ gives injectivity.
\end{proof} 
Let $\mathcal K$ be a Hilbert space and let $U:G\to\mathcal U(\mathcal K)$ be a strongly continuous unitary representation.  The invariant subspace is
\begin{equation}
\label{eq:appB-invariant-subspace}
 \mathcal K^G=\{\xi\in\mathcal K:U(g)\xi=\xi
 \text{ for every }g\in G\}.
\end{equation}

\Dtopic{technical.50}{Gauge projection and spanning-tree coordinates}
\begin{lemma}[Invariant projection]
\label{lem:invariant-projection}
The weak operator integral
\begin{equation}
\label{eq:Haar-projection}
 P_G=\int_GU(g)\,dg
\end{equation}
is the orthogonal projection of $\mathcal K$ onto $\mathcal K^G$.
\end{lemma}

\begin{proof}
For $\xi,\eta\in\mathcal K$, continuity and boundedness of the matrix coefficient $g\mapsto\ip{\eta}{U(g)\xi}$ define a bounded operator $P_G$ by the weak integral.  Left and right Haar invariance give
\begin{equation}
 U(h)P_G=P_G=P_GU(h)
 \qquad(h\in G).
\end{equation}
Thus $\Ran P_G\subset\mathcal K^G$, while $P_G\xi=\xi$ for $\xi\in\mathcal K^G$.  The change of variables $g\mapsto g^{-1}$ gives $P_G^*=P_G$, and a second Haar integration gives $P_G^2=P_G$.  Hence $P_G$ is the orthogonal projection onto $\mathcal K^G$.
\end{proof}

Let $\pi_r:G\to U(V_r)$ be finite-dimensional unitary representations and let $\varepsilon_r\in\{+1,-1\}$.  Define
\begin{equation}
\label{eq:appB-oriented-representation-space}
 V_r^{\varepsilon_r}
 =\begin{cases}
 V_r,&\varepsilon_r=+1,\\
 V_r^*,&\varepsilon_r=-1,
 \end{cases}
\end{equation}
and let $\pi_r^{\varepsilon_r}$ be $\pi_r$ or its contragredient representation accordingly.

\begin{theorem}[Tensor-invariant Haar projection]
\label{thm:appB-tensor-Haar-projection}
On
\begin{equation}
 \mathcal V=\bigotimes_{r=1}^{q}V_r^{\varepsilon_r},
\end{equation}
the operator
\begin{equation}
\label{eq:link-intertwiner-projection}
 \int_G\bigotimes_{r=1}^{q}
 \pi_r^{\varepsilon_r}(g)\,dg
 =P_{\operatorname{Inv}(\mathcal V)}
\end{equation}
is the orthogonal projection onto the invariant tensor space
\begin{equation}
 \operatorname{Inv}(\mathcal V)
 =\{v:(\otimes_r\pi_r^{\varepsilon_r}(g))v=v
 \text{ for all }g\in G\}.
\end{equation}
If $(\iota_\alpha)_{\alpha=1}^{m}$ is an orthonormal basis of this space, then
\begin{equation}
\label{eq:appB-intertwiner-resolution}
 P_{\operatorname{Inv}(\mathcal V)}\,v
 =\sum_{\alpha=1}^{m}
 \ip{\iota_\alpha}{v}\,\iota_\alpha
 \qquad(v\in\mathcal V).
\end{equation}
\end{theorem}

\begin{proof}
The tensor product representation is unitary and finite dimensional, so \eqref{eq:link-intertwiner-projection} is \Cref{lem:invariant-projection} applied to that representation.  The rank-one expansion \eqref{eq:appB-intertwiner-resolution} is the standard orthonormal resolution of a finite-rank orthogonal projection.
\end{proof}

The tensor factors in \eqref{eq:link-intertwiner-projection} are precisely those produced at a lattice link after every incident plaquette character has been expanded into matrix coefficients.  A plaquette traversing the link with the opposite orientation contributes the dual representation.

\begin{corollary}[Central-flux selection rule]
\label{cor:appB-central-flux}
Suppose $G$ is compact and connected.  For every irreducible $\pi$, Schur's lemma defines a central character
\begin{equation}
 \omega_\pi:Z(G)\to\mathbb T,
 \qquad
 \pi(z)=\omega_\pi(z)I.
\end{equation}
If the invariant space in \Cref{thm:appB-tensor-Haar-projection} is nonzero, then
\begin{equation}
\label{eq:appB-central-flux-rule}
 \prod_{r=1}^{q}
 \omega_{\pi_r}(z)^{\varepsilon_r}=1
 \qquad(z\in Z(G)).
\end{equation}
\end{corollary}

\begin{proof}
On the tensor product space, a central element $z$ acts as the scalar on the left-hand side of \eqref{eq:appB-central-flux-rule}.  It must act as the identity on every nonzero invariant vector.  The scalar is therefore one for all $z\in Z(G)$.
\end{proof} 
Let $\Gamma=(V,E)$ be a finite connected graph.  Choose one orientation of every geometric edge and denote the resulting set by $E^+$.  The configuration space and gauge group are
\begin{equation}
\label{eq:appB-graph-configuration}
 \mathscr X_\Gamma=G^{E^+},
 \qquad
 \mathscr G_\Gamma=G^V,
\end{equation}
with normalized product Haar measures.  For $h=(h_v)_{v\in V}$ and $U=(U_e)_{e\in E^+}$, the gauge action is
\begin{equation}
\label{eq:gauge-action-graph}
 (h\cdot U)_e=h_{s(e)}U_eh_{t(e)}^{-1}.
\end{equation}
It preserves product Haar measure.

\begin{definition}[Gauge average]
\label{def:appB-gauge-average}
For $F\in L^1(\mathscr X_\Gamma)$, define
\begin{equation}
\label{eq:gauge-average-graph}
 (\mathscr P_{\mathrm{inv}}F)(U)
 =\int_{\mathscr G_\Gamma}F(h\cdot U)\,dh.
\end{equation}
\end{definition}

\begin{proposition}[Gauge averaging]
\label{prop:gauge-averaging}
For every $1\leq p\leq\infty$, the operator $\mathscr P_{\mathrm{inv}}$ is a positive contraction on $L^p(\mathscr X_\Gamma)$.  On $L^2(\mathscr X_\Gamma)$ it is the orthogonal projection onto
\begin{equation}
 L^2(\mathscr X_\Gamma)^{\mathscr G_\Gamma}
 =\{F:F(h\cdot U)=F(U)\text{ almost everywhere for all }h\}.
\end{equation}
It preserves constants and integrals.  If a bounded operator $A$ commutes with the gauge action, then
\begin{equation}
\label{eq:appB-gauge-average-commutation}
 A\mathscr P_{\mathrm{inv}}
 =\mathscr P_{\mathrm{inv}}A.
\end{equation}
The operator is also contractive on the Fourier algebra $A(G^{E^+})$.
\end{proposition}

\begin{proof}
Positivity and preservation of constants follow directly from \eqref{eq:gauge-average-graph}.  For $1\leq p<\infty$, Jensen's inequality gives
\begin{equation}
 \abs{\mathscr P_{\mathrm{inv}}F(U)}^p
 \leq\int_{\mathscr G_\Gamma}\abs{F(h\cdot U)}^p\,dh.
\end{equation}
Integration over $U$ and invariance of product Haar measure yield
$\norm{\mathscr P_{\mathrm{inv}}F}_p\leq\norm{F}_p$.  The $p=\infty$ estimate is immediate.  Fubini's theorem and measure invariance prove preservation of integrals.

On $L^2$, the gauge action is a strongly continuous unitary representation of the compact group $\mathscr G_\Gamma$.  The orthogonal-projection assertion follows from \Cref{lem:invariant-projection}.  If $A$ commutes with every gauge transformation, integration gives \eqref{eq:appB-gauge-average-commutation}.

Each gauge transformation acts on $G^{E^+}$ by a product of left and right translations in the edge variables.  By \Cref{prop:appB-Fourier-algebra}, these transformations are isometries of $A(G^{E^+})$.  For finite Fourier sums the orbit map is norm-continuous in the Fourier algebra, and the assertion follows by direct integration.  Density of finite Fourier sums in $A(G^{E^+})$ extends the conclusion to every Fourier-algebra element.  The Bochner integral in \eqref{eq:gauge-average-graph} is therefore contractive in the Fourier-algebra norm.
\end{proof}

Choose a root $o\in V$ and a spanning tree $T\subset E$.  Reverse tree-edge orientations if necessary so that every tree edge points away from the root.  For $v\in V$, let $Q_v(U)$ be the ordered holonomy along the unique oriented tree path from $o$ to $v$, with $Q_o(U)=1$.  Put $C=E^+\setminus T$.  For every chord $c\in C$, define the based holonomy
\begin{equation}
\label{eq:appB-based-holonomy}
 H_c(U)=Q_{s(c)}(U)U_cQ_{t(c)}(U)^{-1}.
\end{equation}

\begin{theorem}[Spanning-tree coordinates]
\label{thm:appB-tree-coordinates}
The map
\begin{equation}
\label{eq:appB-tree-coordinate-map}
 \Phi_T:G^{E^+}\longrightarrow
 G^{V\setminus\{o\}}\times G^C,
 \qquad
 U\longmapsto\bigl((Q_v(U))_{v\neq o},
                    (H_c(U))_{c\in C}\bigr)
\end{equation}
is a homeomorphism that carries product Haar measure to product Haar measure.  Under a gauge transformation $h\in G^V$,
\begin{equation}
\label{eq:appB-tree-gauge-covariance}
 Q_v(h\cdot U)=h_oQ_v(U)h_v^{-1},
 \qquad
 H_c(h\cdot U)=h_oH_c(U)h_o^{-1}.
\end{equation}
\end{theorem}

\begin{proof}
For every $v\neq o$, let $e_v$ be the unique tree edge whose terminal vertex is $v$, and let $p(v)$ be its initial vertex.  From the definition of the tree holonomies,
\begin{equation}
\label{eq:appB-tree-edge-inverse}
 U_{e_v}=Q_{p(v)}^{-1}Q_v.
\end{equation}
For a chord $c$,
\begin{equation}
\label{eq:appB-chord-inverse}
 U_c=Q_{s(c)}^{-1}H_cQ_{t(c)}.
\end{equation}
Equations \eqref{eq:appB-tree-edge-inverse} and \eqref{eq:appB-chord-inverse} define a continuous inverse to \eqref{eq:appB-tree-coordinate-map}.  Hence $\Phi_T$ is a homeomorphism.

Order the nonroot vertices by nondecreasing distance from $o$.  The triangular change of variables from the tree edges to the $Q_v$ has unit Jacobian with respect to product Haar measure: at each step $Q_v=Q_{p(v)}U_{e_v}$ is a left translate of $U_{e_v}$.  For fixed tree variables, \eqref{eq:appB-chord-inverse} is a left and right translate of $H_c$ in each chord coordinate, and normalized Haar measure is bi-invariant.  Iterated integration therefore proves the measure statement.

The first identity in \eqref{eq:appB-tree-gauge-covariance} follows by telescopic cancellation along the tree path.  Substitution into \eqref{eq:appB-based-holonomy} gives the second.
\end{proof}

\begin{corollary}[Gauge-orbit and Hilbert-space reduction]
\label{cor:appB-tree-reduction}
The orbit space is canonically homeomorphic, after the choice of $(T,o)$, to
\begin{equation}
\label{eq:appB-orbit-reduction}
 G^C/\operatorname{Ad}G,
\end{equation}
where $G$ acts by simultaneous conjugation.  The map
\begin{equation}
\label{eq:appB-tree-unitary}
 \mathscr J_T:
 L^2(G^C)^{\operatorname{Ad}G}
 \longrightarrow
 L^2(G^{E^+})^{G^V},
 \qquad
 (\mathscr J_Tf)(U)=f((H_c(U))_{c\in C})
\end{equation}
is unitary.
\end{corollary}

\begin{proof}
A based gauge transformation with $h_o=1$ and $h_v=Q_v(U)$ sends all tree variables to the identity and leaves the chord variables equal to $H_c(U)$.  The residual constant gauge transformation $h_v=k$ acts on all chord variables by simultaneous conjugation.  The continuous map $U\mapsto(H_c(U))_{c\in C}$ therefore descends to a continuous bijection from the compact orbit space $G^{E^+}/G^V$ onto the compact quotient $G^C/\operatorname{Ad}G$.  Both quotients are Hausdorff because compact groups act continuously on compact Hausdorff spaces, so the induced bijection is a homeomorphism.  The same gauge-fixing argument proves surjectivity of \eqref{eq:appB-tree-unitary}.  The measure decomposition in \Cref{thm:appB-tree-coordinates} proves that $\mathscr J_T$ is isometric, and hence unitary.
\end{proof} 
Fix an orientation $E^+$ of the graph.  An edge labeling is a map
\begin{equation}
\label{eq:appB-edge-labeling}
 \lambda:E^+\to\widehat G.
\end{equation}
Put $V_e=V_{\lambda(e)}$.  The matrix $\pi_{\lambda(e)}(U_e)$ is regarded, through the canonical identification $\operatorname{End}(V_e)\simeq V_e\otimes V_e^*$, as a tensor carrying a $V_e$ factor at $s(e)$ and a $V_e^*$ factor at $t(e)$.  At a vertex $v$, define
\begin{equation}
\label{eq:appB-vertex-space}
 W_v(\lambda)
 =\bigotimes_{e:s(e)=v}V_e
  \otimes
  \bigotimes_{e:t(e)=v}V_e^*.
\end{equation}
The ordering of tensor factors is fixed once and for all.  Let
\begin{equation}
\label{eq:appB-vertex-invariant-space}
 \mathcal I_v(\lambda)=W_v(\lambda)^G.
\end{equation}
Choose an orthonormal basis
$(\iota_{v,\alpha})_{\alpha=1}^{m_v(\lambda)}$ of this space whenever it is nonzero.

Let $\mathscr R_\lambda$ be the canonical unitary rebracketing
\begin{equation}
 \mathscr R_\lambda:
 \bigotimes_{e\in E^+}(V_e\otimes V_e^*)
 \longrightarrow
 \bigotimes_{v\in V}W_v(\lambda).
\end{equation}
For $\boldsymbol\alpha=(\alpha_v)_{v\in V}$, define
\begin{equation}
\label{eq:appB-spin-network-function}
 \Psi_{\lambda,\boldsymbol\alpha}(U)
 =\left\langle
  \bigotimes_{v\in V}\iota_{v,\alpha_v},
  \mathscr R_\lambda
  \left(
   \bigotimes_{e\in E^+}
   \sqrt{d_{\lambda(e)}}\,
   \pi_{\lambda(e)}(U_e)
  \right)
 \right\rangle.
\end{equation}

\Dtopic{technical.51}{Spin networks and the representation sum}
\begin{lemma}[Gauge invariance]
\label{lem:appB-spin-network-invariance}
Every function in \eqref{eq:appB-spin-network-function} is continuous and gauge invariant.
\end{lemma}

\begin{proof}
Continuity is immediate.  Under \eqref{eq:gauge-action-graph}, the edge tensor transforms as
\begin{equation}
 \pi_{\lambda(e)}(U_e)
 \longmapsto
 \pi_{\lambda(e)}(h_{s(e)})
 \pi_{\lambda(e)}(U_e)
 \pi_{\lambda(e)}(h_{t(e)})^{-1}.
\end{equation}
After rebracketing, the total tensor is acted on at each vertex by the representation on $W_v(\lambda)$.  Every $\iota_{v,\alpha_v}$ is invariant, and the inner product in \eqref{eq:appB-spin-network-function} is therefore unchanged.
\end{proof}

\begin{theorem}[Spin-network orthonormal basis]
\label{thm:appB-spin-network-basis}
As $\lambda$ ranges over all edge labelings and $\boldsymbol\alpha$ ranges over orthonormal intertwiner labels, the nonzero functions
\begin{equation}
 \Psi_{\lambda,\boldsymbol\alpha}
\end{equation}
form an orthonormal basis of
$L^2(G^{E^+})^{G^V}$.
\end{theorem}

\begin{proof}
For one edge and one irreducible $\pi$, Schur orthogonality shows that the map
\begin{equation}
\label{eq:appB-edge-PW-unitary}
 \mathcal U_\pi:V_\pi\otimes V_\pi^*
 \longrightarrow L^2(G),
 \qquad
 \mathcal U_\pi(\xi)(g)
 =\left\langle\xi,
 \sqrt{d_\pi}\,\pi(g)\right\rangle_{\mathrm{HS}}
\end{equation}
is unitary onto the $\pi$ matrix-coefficient subspace.  Tensoring over edges and summing over labelings gives the Peter-Weyl orthogonal decomposition
\begin{equation}
\label{eq:appB-edge-PW-decomposition}
 L^2(G^{E^+})
 \simeq
 \widehat\bigoplus_{\lambda:E^+\to\widehat G}
 \bigotimes_{e\in E^+}(V_e\otimes V_e^*).
\end{equation}
Under rebracketing, the gauge group $G^V$ acts independently on the factors $W_v(\lambda)$.  Hence
\begin{equation}
\label{eq:appB-invariant-factorization}
 \left(\bigotimes_{v\in V}W_v(\lambda)\right)^{G^V}
 =\bigotimes_{v\in V}W_v(\lambda)^G
 =\bigotimes_{v\in V}\mathcal I_v(\lambda).
\end{equation}
The gauge projection on the fixed labeling sector factorizes as the tensor product of the vertex Haar projections.  Hence its range is the tensor product in \eqref{eq:appB-invariant-factorization}, and the tensors $\otimes_v\iota_{v,\alpha_v}$ form an orthonormal basis of that range.  Their images under the unitary Peter-Weyl map are exactly the functions \eqref{eq:appB-spin-network-function}.  Orthogonality and completeness follow.
\end{proof}

\begin{corollary}[Parseval formula in the physical sector]
\label{cor:appB-spin-network-Parseval}
Every $F\in L^2(G^{E^+})^{G^V}$ has a unique expansion
\begin{equation}
\label{eq:appB-spin-network-expansion}
 F=\sum_{\lambda,\boldsymbol\alpha}
 \widehat F(\lambda,\boldsymbol\alpha)
 \Psi_{\lambda,\boldsymbol\alpha}
\end{equation}
converging in $L^2$, and
\begin{equation}
\label{eq:appB-spin-network-Parseval}
 \norm{F}_2^2
 =\sum_{\lambda,\boldsymbol\alpha}
 \abs{\widehat F(\lambda,\boldsymbol\alpha)}^2.
\end{equation}
\end{corollary}

\begin{proof}
This is Parseval's theorem for the orthonormal basis of \Cref{thm:appB-spin-network-basis}.
\end{proof}

\begin{lemma}[Orientation independence]
\label{lem:appB-orientation-independence}
Reversing the chosen orientation of an edge replaces its label $\pi$ by the contragredient label $\overline\pi$ and transports the adjacent intertwiner spaces by canonical unitary duality maps.  Under this reindexing, the spin-network basis is unchanged as a set of functions.
\end{lemma}

\begin{proof}
For the reversed edge variable $U_{\bar e}=U_e^{-1}$,
\begin{equation}
 \pi(U_e^{-1})
 \simeq\overline\pi(U_e)^{\mathsf T},
\end{equation}
and the canonical unitary identification
$V_{\overline\pi}\simeq V_\pi^*$ exchanges the source and target tensor factors.  Applying these duality identifications at the two incident vertices transforms \eqref{eq:appB-spin-network-function} into the same scalar contraction.  Since the transformations are unitary, orthonormal intertwiner bases are carried to orthonormal intertwiner bases.
\end{proof}

The central-flux condition in \Cref{cor:appB-central-flux} becomes a conservation law at each vertex of every nonzero spin network.  For $G=\mathrm{SU}(N)$, it is precisely conservation of $N$-ality between incoming and outgoing edge labels.
Let $\mathcal K=(V,E,F)$ be a finite oriented two-complex.  Every face $f\in F$ is assigned an oriented cyclic boundary word
\begin{equation}
\label{eq:appB-face-boundary-word}
 \partial f=e_{f,1}^{\varepsilon_{f,1}}
 e_{f,2}^{\varepsilon_{f,2}}\cdots
 e_{f,n_f}^{\varepsilon_{f,n_f}},
 \qquad
 \varepsilon_{f,r}\in\{+1,-1\}.
\end{equation}
For $U\in G^E$, define
\begin{equation}
\label{eq:appB-face-holonomy}
 U_f(U)=\prod_{r=1}^{n_f}U_{e_{f,r}}^{\varepsilon_{f,r}}
\end{equation}
with the order prescribed by the boundary word.  Let $w_f\in\mathscr W_{\mathrm{cl}}(G)$ have expansion
\begin{equation}
\label{eq:appB-face-weight-expansion}
 w_f(g)=\sum_{\pi\in\widehat G}a_{f,\pi}\chi_\pi(g).
\end{equation}
The finite-volume partition function is
\begin{equation}
\label{eq:appB-two-complex-partition}
 Z_{\mathcal K}(w)
 =\int_{G^E}\prod_{f\in F}w_f(U_f(U))
 \prod_{e\in E}dU_e.
\end{equation}

\begin{theorem}[Absolutely convergent representation expansion and spin-foam resolution]
\label{thm:appB-spin-foam-expansion}
The partition function \eqref{eq:appB-two-complex-partition} has the absolutely convergent expansion
\begin{equation}
\label{eq:appB-spin-foam-expansion}
 Z_{\mathcal K}(w)
 =\sum_{\lambda:F\to\widehat G}
  \left(\prod_{f\in F}a_{f,\lambda(f)}\right)
  \mathcal A_{\mathcal K}(\lambda),
\end{equation}
where
\begin{equation}
\label{eq:appB-spin-foam-amplitude}
 \mathcal A_{\mathcal K}(\lambda)
 =\int_{G^E}
  \prod_{f\in F}\chi_{\lambda(f)}(U_f(U))
  \prod_{e\in E}dU_e
\end{equation}
satisfies
\begin{equation}
\label{eq:appB-spin-foam-amplitude-bound}
 \abs{\mathcal A_{\mathcal K}(\lambda)}
 \leq\prod_{f\in F}d_{\lambda(f)}.
\end{equation}
For every edge $e$, collect all occurrences of $e$ in the incident face boundaries and define
\begin{equation}
\label{eq:appB-edge-incidence-space}
 \mathcal V_e(\lambda)
 =\bigotimes_{(f,r):e_{f,r}=e}
 V_{\lambda(f)}^{\varepsilon_{f,r}}.
\end{equation}
Then $\mathcal A_{\mathcal K}(\lambda)$ is the canonical contraction of the orthogonal projectors
\begin{equation}
\label{eq:appB-edge-projectors-spin-foam}
 P_e(\lambda)
 =P_{\operatorname{Inv}(\mathcal V_e(\lambda))}.
\end{equation}
For each fixed face labeling, choosing orthonormal bases of all invariant spaces expands this contraction into a finite sum over edge intertwiners, the usual spin-foam resolution.  The absolute convergence assertion concerns the outer sum over face representations; no separate claim of absolute summability of individually resolved intertwiner terms is required.
\end{theorem}

\begin{proof}
The character bound and the Wiener norm give
\begin{align}
 &\sum_{\lambda:F\to\widehat G}
 \left(\prod_{f\in F}\abs{a_{f,\lambda(f)}}\right)
 \int_{G^E}
 \prod_{f\in F}
 \abs{\chi_{\lambda(f)}(U_f(U))}
 \prod_{e\in E}dU_e \\
 &\qquad\leq
 \sum_{\lambda:F\to\widehat G}
 \prod_{f\in F}
 \abs{a_{f,\lambda(f)}}d_{\lambda(f)}
 =\prod_{f\in F}\norm{w_f}_{\mathscr W}<\infty.
\end{align}
Tonelli's theorem therefore justifies expansion of all face weights and interchange of the representation sums with Haar integration.  This proves \eqref{eq:appB-spin-foam-expansion}; the same estimate gives \eqref{eq:appB-spin-foam-amplitude-bound}.

Expand each face character as a trace of the ordered product of representation matrices along \eqref{eq:appB-face-boundary-word}.  After all matrix indices are written explicitly, every occurrence of a fixed edge variable $U_e$ appears in the tensor representation on \eqref{eq:appB-edge-incidence-space}.  Haar integration over $U_e$ is therefore exactly the invariant projection in \eqref{eq:link-intertwiner-projection}.  The matrix indices originally contracted around the face boundaries prescribe a canonical complete contraction of the projectors $P_e(\lambda)$.  Finally, inserting the orthonormal resolution \eqref{eq:appB-intertwiner-resolution} at every edge produces a finite sum over choices of edge intertwiners.  This is the asserted spin-foam expansion.
\end{proof}

\begin{corollary}[Spin-network insertion]
\label{cor:appB-spin-network-insertion}
Let $\Psi$ be a finite spin-network function supported on a subgraph of the one-skeleton of $\mathcal K$.  Then
\begin{equation}
 \int_{G^E}\Psi(U)
 \prod_{f\in F}w_f(U_f(U))\prod_{e\in E}dU_e
\end{equation}
has an absolutely convergent representation sum obtained from \Cref{thm:appB-spin-foam-expansion} by adjoining the spin-network representation factors to the corresponding edge incidence spaces.  If $\Psi\in A(G^E)$, the absolute value of the inserted integral is bounded by
\begin{equation}
\label{eq:appB-source-Wiener-bound}
 \norm{\Psi}_{A(G^E)}
 \prod_{f\in F}\norm{w_f}_{\mathscr W}.
\end{equation}
\end{corollary}

\begin{proof}
A finite spin network is a finite contraction of matrix coefficients.  Its insertion therefore adds finitely many tensor factors to the edge integrals, and \Cref{thm:appB-tensor-Haar-projection} gives the modified invariant projectors.  Absolute convergence follows first for a single coefficient from the bound $\abs{u_{ij}^\pi}\leq1$.  In general, Haar probability measure, the inequalities $\norm{\Psi}_\infty\leq\norm{\Psi}_{A(G^E)}$ and $\norm{w_f}_\infty\leq\norm{w_f}_{\mathscr W}$, and Fubini's theorem give \eqref{eq:appB-source-Wiener-bound}.
\end{proof}

Suppose now that every face carries the same normalized central weight
\begin{equation}
\label{eq:appB-normalized-weight}
 \widetilde w(g)
 =1+\sum_{\pi\neq\mathbf1}b_\pi\chi_\pi(g),
 \qquad
 \vartheta(\widetilde w)
 =\sum_{\pi\neq\mathbf1}d_\pi\abs{b_\pi}<\infty.
\end{equation}
For a nonempty face set $X\subset F$, define its raw nontrivial representation amplitude by
\begin{equation}
\label{eq:appB-raw-polymer-amplitude}
 z(X)
 =\sum_{\lambda:X\to\widehat G\setminus\{\mathbf1\}}
  \left(\prod_{f\in X}b_{\lambda(f)}\right)
  \int_{G^{E(X)}}
  \prod_{f\in X}\chi_{\lambda(f)}(U_f)
  \prod_{e\in E(X)}dU_e,
\end{equation}
where $E(X)$ is the set of edges occurring in the boundaries of faces in $X$.

\begin{theorem}[Complete representation-sum estimate]
\label{thm:appB-representation-sum-bound}
The sum in \eqref{eq:appB-raw-polymer-amplitude} converges absolutely and
\begin{equation}
\label{eq:decorated-representation-sum}
 \sum_{\lambda:X\to\widehat G\setminus\{\mathbf1\}}
 \left(\prod_{f\in X}\abs{b_{\lambda(f)}}\right)
 \left|
  \int_{G^{E(X)}}
  \prod_{f\in X}\chi_{\lambda(f)}(U_f)
  \prod_{e\in E(X)}dU_e
 \right|
 \leq\vartheta(\widetilde w)^{\abs{X}}.
\end{equation}
Consequently,
\begin{equation}
\label{eq:appB-polymer-amplitude-bound}
 \abs{z(X)}\leq\vartheta(\widetilde w)^{\abs{X}}.
\end{equation}
The estimate controls the complete Haar-integrated amplitude, in which the invariant-tensor projections, their multiplicities, and all allowed branching and self-intersection patterns are incorporated exactly.  It does not replace the full amplitude by a separate product of multiplicity bounds.
\end{theorem}

\begin{proof}
For a fixed labeling,
\begin{equation}
 \left|
  \int_{G^{E(X)}}
  \prod_{f\in X}\chi_{\lambda(f)}(U_f)
  \prod_{e\in E(X)}dU_e
 \right|
 \leq\prod_{f\in X}d_{\lambda(f)}.
\end{equation}
Summing this bound factorizes over the faces:
\begin{align}
 &\sum_{\lambda:X\to\widehat G\setminus\{\mathbf1\}}
 \prod_{f\in X}
 \abs{b_{\lambda(f)}}d_{\lambda(f)} \\
 &\qquad=
 \prod_{f\in X}
 \sum_{\pi\neq\mathbf1}d_\pi\abs{b_\pi}
 =\vartheta(\widetilde w)^{\abs{X}}.
\end{align}
This proves \eqref{eq:decorated-representation-sum} and absolute convergence.  The triangle inequality yields \eqref{eq:appB-polymer-amplitude-bound}.  The intertwiner interpretation follows from \Cref{thm:appB-spin-foam-expansion}: Haar integration has already assembled the invariant tensor contractions into the projectors $P_e(\lambda)$, so the bound is applied to the complete projected amplitude rather than to an artificially separated multiplicity factor.
\end{proof}

\begin{corollary}[Wilson strong-coupling estimate]
\label{cor:appB-Wilson-polymer-bound}
For the normalized Wilson weight
\begin{equation}
 \widetilde w_\beta(g)=\frac{w_\beta(g)}{c_0(\beta)},
\end{equation}
the amplitudes in \eqref{eq:appB-raw-polymer-amplitude} satisfy
\begin{equation}
\label{eq:appB-Wilson-polymer-bound}
 \abs{z_\beta(X)}
 \leq\vartheta(\beta)^{\abs{X}}
 \leq(e^\beta-1)^{\abs{X}}.
\end{equation}
If a source $\Psi\in A(G^{E(X)})$ is inserted, the right-hand side is multiplied by at most $\norm{\Psi}_{A(G^{E(X)})}$.
\end{corollary}

\begin{proof}
Apply \Cref{thm:appB-representation-sum-bound} with the normalized coefficients in \eqref{eq:normalized-character-coeff}, then use \Cref{cor:appB-theta-bound}.  The source estimate follows from \eqref{eq:appB-source-Wiener-bound} applied after the trivial face contribution has been removed.
\end{proof}

The results above close the group-theoretic part of the finite-volume character expansion.  They show that the infinite representation sums and all invariant-tensor multiplicities reduce to the scalar quantity $\vartheta(\beta)$ in the strong-coupling estimate.  Geometric counting of connected face sets, source-dependent cluster bounds, thermodynamic limits, and cutoff-uniform renormalization estimates are separate analytic problems and are not consequences of compact-group harmonic analysis alone.

\section{Polymer expansions and geometric clustering}
\label{app:polymer}
\bookmark[level=1,dest=appendix.R]{Appendix R. Polymer expansions and geometric clustering}
Polymer expansions convert a local perturbation of a product measure into a gas of connected objects whose incompatibility is geometric.  Their usefulness in lattice gauge theory rests on three distinct facts that must not be conflated.  The first is an exact algebraic decomposition of a finite-volume partition function into compatible connected supports.  The second is an absolute-convergence theorem for the logarithm of the resulting polymer partition function.  The third is a geometric estimate showing that clusters carrying several source marks must have a size proportional to the separation of the source supports.  The present appendix proves these statements in a form adapted to the strong-coupling and renormalization arguments used in the main text.  The underlying combinatorics goes back to Mayer theory, the Penrose tree identity, and the abstract convergence criterion of Koteck\'y and Preiss \cite{Penrose1967,r55,Ruelle1969,Brydges1986}.  Correlation expansions in closely related formulations are developed in \cite{GruberKunz1971,Ueltschi2004,FernandezProcacci2007}. 
\Dtopic{technical.52}{Connected clusters and convergence}
\begin{definition}[Abstract polymer system]
\label{def:appC-polymer-system}
An abstract polymer system is a countable set \(\mathscr P\) equipped with a symmetric reflexive relation \(\not\sim\), called incompatibility.  Thus \(\gamma\not\sim\eta\) if and only if \(\eta\not\sim\gamma\), and \(\gamma\not\sim\gamma\) for every \(\gamma\in\mathscr P\).  A finite subset \(\Gamma\subset\mathscr P\) is compatible when distinct elements of \(\Gamma\) are pairwise compatible.  An activity is a function \(z:\mathscr P\to\mathbb C\).
\end{definition}

For a finite set \(\mathscr P_0\subset\mathscr P\), the hard-core partition function is
\begin{equation}
\label{eq:polymer-partition-app}
 \Xi_{\mathscr P_0}(z)
 =\sum_{\substack{\Gamma\subset\mathscr P_0\\
                  \Gamma\text{ compatible}}}
  \prod_{\gamma\in\Gamma}z(\gamma),
\end{equation}
where the empty family contributes one.  For an ordered tuple
\(\boldsymbol\gamma=(\gamma_1,\ldots,\gamma_n)\in\mathscr P^n\), define
\begin{equation}
\label{eq:appC-Mayer-bond}
 f_{ij}(\boldsymbol\gamma)
 =-\mathbf 1_{\{\gamma_i\not\sim\gamma_j\}},
 \qquad 1\le i<j\le n.
\end{equation}
Let \(\mathcal C_n\) denote the set of connected simple graphs on
\(\{1,\ldots,n\}\).  The Ursell coefficient is
\begin{equation}
\label{eq:ursell-coeff}
 \phi^T(\gamma_1,\ldots,\gamma_n)
 =\begin{cases}
  1,&n=1,\\
  \displaystyle
  \sum_{G\in\mathcal C_n}
  \prod_{\{i,j\}\in E(G)}f_{ij}(\boldsymbol\gamma),&n\ge2.
 \end{cases}
\end{equation}

\begin{lemma}[Graph expansion of the hard-core constraint]
\label{lem:appC-graph-expansion}
For every finite \(\mathscr P_0\subset\mathscr P\),
\begin{equation}
\label{eq:appC-tuple-partition}
 \Xi_{\mathscr P_0}(z)
 =\sum_{n\ge0}\frac1{n!}
  \sum_{\boldsymbol\gamma\in\mathscr P_0^n}
  \left(\prod_{i=1}^n z(\gamma_i)\right)
  \prod_{1\le i<j\le n}\bigl(1+f_{ij}(\boldsymbol\gamma)\bigr).
\end{equation}
The sum over \(n\) terminates at \(|\mathscr P_0|\).
\end{lemma}

\begin{proof}
If a tuple contains a repeated polymer, then the factor corresponding to the repeated pair is \(1+f_{ij}=0\), because incompatibility is reflexive.  If two distinct entries are incompatible, the corresponding factor again vanishes.  Conversely, for a tuple of distinct pairwise compatible polymers every factor is one.  Every compatible set of cardinality \(n\) occurs in exactly \(n!\) orders, and therefore the factor \(1/n!\) converts the ordered-tuple sum into the compatible-set sum in \eqref{eq:polymer-partition-app}.  No tuple of length greater than \(|\mathscr P_0|\) survives.
\end{proof}

\begin{theorem}[Mayer connected-graph identity]
\label{thm:appC-Mayer-identity}
As a formal power series in the activities,
\begin{equation}
\label{eq:cluster-log-app}
 \log \Xi_{\mathscr P_0}(z)
 =\sum_{n\ge1}\frac1{n!}
  \sum_{(\gamma_1,\ldots,\gamma_n)\in\mathscr P_0^n}
  \phi^T(\gamma_1,\ldots,\gamma_n)
  \prod_{i=1}^n z(\gamma_i).
\end{equation}
Whenever the series on the right converges absolutely along the radial segment
\(tz\), \(0\le t\le1\), it is the analytic logarithm normalized by
\(\log\Xi_{\mathscr P_0}(0)=0\).
\end{theorem}

\begin{proof}
Expanding the product in \eqref{eq:appC-tuple-partition} gives
\begin{equation}
\label{eq:appC-all-graph-sum}
 \prod_{1\le i<j\le n}(1+f_{ij})
 =\sum_{G\in\mathcal G_n}
  \prod_{\{i,j\}\in E(G)}f_{ij},
\end{equation}
where \(\mathcal G_n\) is the set of all simple graphs on \(\{1,\ldots,n\}\).  Every graph decomposes uniquely into its connected components.  If \(\pi\) is the partition of \(\{1,\ldots,n\}\) into those components, then the contribution of all graphs with component partition \(\pi\) is
\begin{equation}
\label{eq:appC-component-factorization}
 \prod_{B\in\pi}
 \left(
  \sum_{G_B\in\mathcal C_B}
  \prod_{\{i,j\}\in E(G_B)}f_{ij}
 \right),
\end{equation}
where \(\mathcal C_B\) is the set of connected graphs on the vertex set \(B\).  Expanding the exponential of the right-hand side of \eqref{eq:cluster-log-app} produces exactly the sum over set partitions \(\pi\) and the product in \eqref{eq:appC-component-factorization}; the factor \(1/k!\) from the exponential and the factorials attached to the connected blocks give the standard labelled exponential formula.  Hence exponentiating the connected series reproduces \eqref{eq:appC-tuple-partition} coefficient by coefficient.

Suppose now that the connected series converges absolutely for every \(tz\), \(0\le t\le1\), and locally uniformly for \(|t|<1\).  Its exponential and \(\Xi_{\mathscr P_0}(tz)\) are analytic functions of \(t\) near the origin and have identical Taylor series there.  The identity theorem gives equality for \(|t|<1\), and absolute convergence at \(t=1\) gives equality at the endpoint by continuity.  In particular \(\Xi_{\mathscr P_0}(z)\ne0\) and the connected series is the logarithm determined by its value zero at the origin.  This is the Mayer identity in the hard-core setting \cite{Ruelle1969,Brydges1986}.
\end{proof}

The convergence argument is based on a tree bound.  A complete hard-core proof is included because it fixes the normalization used below.

\begin{lemma}[Penrose partition of connected graphs]
\label{lem:appC-Penrose-partition}
Let \(H\) be a finite connected simple graph on \(\{1,\ldots,n\}\), and fix a strict total order on \(E(H)\).  For a spanning tree \(T\subset H\), let \(P_T(e)\) be the unique path in \(T\) joining the endpoints of an edge \(e\notin E(T)\), and set
\begin{equation}
\label{eq:appC-Penrose-closure}
 R(T)
 =T\cup
 \left\{e\in E(H)\setminus E(T):
 e>\max P_T(e)\right\}.
\end{equation}
Then the family of intervals
\begin{equation}
\label{eq:appC-graph-intervals}
 [T,R(T)]
 =\{G:T\subset G\subset R(T)\},
\end{equation}
indexed by the spanning trees of \(H\), is a partition of the connected spanning subgraphs of \(H\).
\end{lemma}

\begin{proof}
Apply Kruskal's algorithm using the fixed edge order.  Every connected spanning graph \(G\subset H\) has a unique minimum spanning tree \(\tau(G)\).  Let \(T=\tau(G)\).  If \(e\in E(G)\setminus E(T)\) were smaller than the largest edge on \(P_T(e)\), replacing that largest edge by \(e\) would produce a spanning tree of \(G\) smaller than \(T\), contradicting minimality.  Therefore \(G\subset R(T)\), while \(T\subset G\) holds by construction.

Conversely, suppose \(T\subset G\subset R(T)\).  Every non-tree edge \(e\in E(G)\setminus E(T)\) is larger than every edge of \(P_T(e)\).  During Kruskal's algorithm all edges of \(P_T(e)\) are considered before \(e\), so the endpoints of \(e\) are already connected when \(e\) is reached and \(e\) is rejected.  Thus the algorithm returns \(T\).  Hence \(\tau(G)=T\) if and only if \(T\subset G\subset R(T)\), proving both coverage and disjointness of the intervals.
\end{proof}

\begin{theorem}[Hard-core tree-graph inequality]
\label{thm:appC-tree-graph}
For every \(n\ge2\) and every tuple \((\gamma_1,\ldots,\gamma_n)\),
\begin{equation}
\label{eq:appC-tree-graph}
 \left|\phi^T(\gamma_1,\ldots,\gamma_n)\right|
 \le
 \sum_{T\in\mathcal T_n}
 \prod_{\{i,j\}\in E(T)}
 \mathbf1_{\{\gamma_i\not\sim\gamma_j\}},
\end{equation}
where \(\mathcal T_n\) is the set of labelled spanning trees on
\(\{1,\ldots,n\}\).
\end{theorem}

\begin{proof}
Let \(H\) be the incompatibility graph of the tuple: \(\{i,j\}\in E(H)\) exactly when \(\gamma_i\not\sim\gamma_j\).  If \(H\) is disconnected, no connected graph in \eqref{eq:ursell-coeff} is supported by \(H\), and both sides of \eqref{eq:appC-tree-graph} vanish.  Suppose that \(H\) is connected.  Since every nonzero factor in \eqref{eq:ursell-coeff} equals \(-1\),
\begin{equation}
\label{eq:appC-alternating-connected}
 \phi^T(\gamma_1,\ldots,\gamma_n)
 =\sum_{\substack{G\subset H\\G\text{ connected spanning}}}
  (-1)^{|E(G)|}.
\end{equation}
Partition the connected spanning subgraphs by \cref{lem:appC-Penrose-partition}.  The sum over the interval associated with a spanning tree \(T\) is
\begin{equation}
\label{eq:appC-interval-sum}
 \sum_{T\subset G\subset R(T)}(-1)^{|E(G)|}
 =(-1)^{n-1}
  (1-1)^{|E(R(T))\setminus E(T)|}.
\end{equation}
Its absolute value is at most one.  Summing over the spanning trees of \(H\) yields the number of terms on the right-hand side of \eqref{eq:appC-tree-graph}.  This is the hard-core form of the Penrose tree identity \cite{Penrose1967,FernandezProcacci2007}.
\end{proof} 
The rooted-tree majorant will be used with nonnegative activities.  For \(\gamma\in\mathscr P\), define
\begin{equation}
\label{eq:appC-rooted-tree-series}
 \mathcal R(\gamma)
 =\sum_{n\ge0}\frac1{n!}
  \sum_{\gamma_1,\ldots,\gamma_n\in\mathscr P}
  \sum_{T\in\mathcal T_{n+1}^{(0)}}
  \left(
   \prod_{\{i,j\}\in E(T)}
   \mathbf1_{\{\gamma_i\not\sim\gamma_j\}}
  \right)
  \prod_{i=1}^n |z(\gamma_i)|,
\end{equation}
where vertex \(0\) is the root and carries the fixed polymer \(\gamma_0=\gamma\).

\begin{lemma}[Rooted-tree recursion]
\label{lem:appC-rooted-tree-recursion}
Let \(\mathcal R_k(\gamma)\) be the series \eqref{eq:appC-rooted-tree-series} restricted to rooted trees of depth at most \(k\).  Then
\begin{equation}
\label{eq:appC-root-recursion}
 \mathcal R_0(\gamma)=1,
 \qquad
 \mathcal R_{k+1}(\gamma)
 =\exp\left
 \{\sum_{\eta:\eta\not\sim\gamma}
       |z(\eta)|\mathcal R_k(\eta)
 \right\}.
\end{equation}
Moreover \(\mathcal R_k(\gamma)\) increases to \(\mathcal R(\gamma)\).
\end{lemma}

\begin{proof}
A rooted tree of depth at most \(k+1\) is determined uniquely by the unordered finite family of child subtrees attached to the root.  Each child is labelled by a polymer \(\eta\not\sim\gamma\), contributes the activity \(|z(\eta)|\), and carries an independent rooted tree of depth at most \(k\), whose total weight is \(\mathcal R_k(\eta)\).  If the root has \(m\) children, the exponential generating function for an unordered family gives the factor \(1/m!\).  Summing over the child labels and over \(m\ge0\) therefore gives
\begin{equation}
 \sum_{m\ge0}\frac1{m!}
 \left(
  \sum_{\eta:\eta\not\sim\gamma}
  |z(\eta)|\mathcal R_k(\eta)
 \right)^m,
\end{equation}
which is \eqref{eq:appC-root-recursion}.  All coefficients are nonnegative, so increasing the allowed depth increases the series.  Every finite rooted tree has finite depth, and monotone convergence yields the full series.
\end{proof}

\begin{theorem}[Koteck\'y-Preiss convergence]
\label{thm:kp-app}
Suppose that there exists a function \(a:\mathscr P\to[0,\infty)\) such that
\begin{equation}
\label{eq:kp-app-condition}
 \sum_{\eta:\eta\not\sim\gamma}
 |z(\eta)|e^{a(\eta)}
 \le a(\gamma)
 \qquad(\gamma\in\mathscr P).
\end{equation}
Then
\begin{equation}
\label{eq:kp-anchored-bound}
 \sum_{n\ge1}\frac1{(n-1)!}
 \sum_{\gamma_2,\ldots,\gamma_n\in\mathscr P}
 \left|\phi^T(\gamma,\gamma_2,\ldots,\gamma_n)\right|
 \prod_{i=2}^n|z(\gamma_i)|
 \le e^{a(\gamma)}.
\end{equation}
Consequently, for every finite \(\mathscr P_0\subset\mathscr P\), the connected series \eqref{eq:cluster-log-app} converges absolutely and
\begin{equation}
\label{eq:appC-log-absolute-bound}
 \sum_{n\ge1}\frac1{n!}
 \sum_{\boldsymbol\gamma\in\mathscr P_0^n}
 |\phi^T(\boldsymbol\gamma)|
 \prod_{i=1}^n|z(\gamma_i)|
 \le
 \sum_{\gamma\in\mathscr P_0}|z(\gamma)|e^{a(\gamma)}.
\end{equation}
The partition function \(\Xi_{\mathscr P_0}(z)\) is nonzero and its logarithm is given by \eqref{eq:cluster-log-app}.
\end{theorem}

\begin{proof}
The tree-graph inequality bounds the left-hand side of \eqref{eq:kp-anchored-bound} by the rooted-tree series \(\mathcal R(\gamma)\).  We prove by induction that
\begin{equation}
\label{eq:appC-rooted-induction}
 \mathcal R_k(\gamma)\le e^{a(\gamma)}.
\end{equation}
The assertion is immediate for \(k=0\).  If it holds at depth \(k\), then the recursion \eqref{eq:appC-root-recursion} and the hypothesis \eqref{eq:kp-app-condition} give
\begin{equation}
 \mathcal R_{k+1}(\gamma)
 \le
 \exp\left
 \{\sum_{\eta:\eta\not\sim\gamma}
 |z(\eta)|e^{a(\eta)}\right\}
 \le e^{a(\gamma)}.
\end{equation}
Monotone convergence proves \eqref{eq:kp-anchored-bound}.

For the unanchored series, distinguish the first polymer in each ordered tuple.  Since \(1/n!\le1/(n-1)!\),
\begin{align}
 &\sum_{n\ge1}\frac1{n!}
  \sum_{\boldsymbol\gamma\in\mathscr P_0^n}
  |\phi^T(\boldsymbol\gamma)|
  \prod_{i=1}^n|z(\gamma_i)|
 \notag\\
 &\qquad\le
 \sum_{\gamma_1\in\mathscr P_0}|z(\gamma_1)|
 \sum_{n\ge1}\frac1{(n-1)!}
 \sum_{\gamma_2,\ldots,\gamma_n\in\mathscr P}
 |\phi^T(\gamma_1,\ldots,\gamma_n)|
 \prod_{i=2}^n|z(\gamma_i)|,
\end{align}
which is bounded by the right-hand side of \eqref{eq:appC-log-absolute-bound}.  The same criterion holds for the scaled activities \(tz\) whenever \(|t|\le1\).  The analytic conclusion and nonvanishing therefore follow from \cref{thm:appC-Mayer-identity}.  This proves the abstract Koteck\'y-Preiss theorem in the normalization used here \cite{r55}.
\end{proof}

\begin{corollary}[Nontrivial anchored clusters]
\label{cor:appC-nontrivial-anchor}
Under the hypotheses of \cref{thm:kp-app},
\begin{equation}
\label{eq:appC-nontrivial-anchor}
 \sum_{n\ge2}\frac1{(n-1)!}
 \sum_{\gamma_2,\ldots,\gamma_n}
 |\phi^T(\gamma,\gamma_2,\ldots,\gamma_n)|
 \prod_{i=2}^n|z(\gamma_i)|
 \le e^{a(\gamma)}-1.
\end{equation}
\end{corollary}

\begin{proof}
The term with \(n=1\) in \eqref{eq:kp-anchored-bound} equals one.  Subtracting it gives the assertion.
\end{proof}

\begin{corollary}[Weighted cluster tail]
\label{cor:appC-weighted-tail}
Let \(s:\mathscr P\to[1,\infty)\) and \(\mu>0\).  Suppose that the weighted activities
\begin{equation}
\label{eq:appC-weighted-activities}
 z_\mu(\gamma)=e^{\mu s(\gamma)}z(\gamma)
\end{equation}
satisfy \eqref{eq:kp-app-condition} with the same function \(a\).  For a fixed root \(\gamma\), the absolute contribution of clusters satisfying
\(\sum_{i=1}^n s(\gamma_i)\ge R\) is at most
\begin{equation}
\label{eq:appC-weighted-tail}
 e^{-\mu R}e^{\mu s(\gamma)+a(\gamma)}.
\end{equation}
\end{corollary}

\begin{proof}
For every cluster in the indicated set,
\begin{equation}
 \prod_{i=2}^n|z(\gamma_i)|
 =e^{-\mu\sum_{i=2}^n s(\gamma_i)}
  \prod_{i=2}^n|z_\mu(\gamma_i)|
 \le
 e^{-\mu(R-s(\gamma))}
 \prod_{i=2}^n|z_\mu(\gamma_i)|.
\end{equation}
Apply \eqref{eq:kp-anchored-bound} to the weighted activities.
\end{proof} 
\Dtopic{technical.53}{Source derivatives and spatial decay}
\begin{definition}[Uniformly admissible analytic source family]
\label{def:appC-source-family}
Let
\begin{equation}
\label{eq:appC-polydisc}
 \mathbb D(\boldsymbol\rho)
 =\{\boldsymbol s=(s_1,\ldots,s_m)\in\mathbb C^m:
   |s_j|<\rho_j\}
\end{equation}
be a polydisc.  A family \(z_{\boldsymbol s}:\mathscr P\to\mathbb C\) is uniformly admissible on the closed polydisc
\(\overline{\mathbb D}(\boldsymbol\rho)\) when every
\(s\mapsto z_{\boldsymbol s}(\gamma)\) is analytic in a neighborhood of that closed polydisc and the majorant
\begin{equation}
\label{eq:appC-source-majorant}
 \widehat z(\gamma)
 =\sup_{\boldsymbol s\in\overline{\mathbb D}(\boldsymbol\rho)}
  |z_{\boldsymbol s}(\gamma)|
\end{equation}
satisfies the Koteck\'y-Preiss criterion
\begin{equation}
\label{eq:appC-source-KP}
 \sum_{\eta:\eta\not\sim\gamma}
 \widehat z(\eta)e^{a(\eta)}
 \le a(\gamma).
\end{equation}
\end{definition}

\begin{theorem}[Normal analyticity and source differentiation]
\label{thm:source-diff-app}
Let \(z_{\boldsymbol s}\) be uniformly admissible on
\(\overline{\mathbb D}(\boldsymbol\rho)\).  For every finite
\(\mathscr P_0\subset\mathscr P\), the connected series
\begin{equation}
\label{eq:appC-source-cluster-series}
 \mathcal L_{\mathscr P_0}(\boldsymbol s)
 =\sum_{n\ge1}\frac1{n!}
  \sum_{\boldsymbol\gamma\in\mathscr P_0^n}
  \phi^T(\boldsymbol\gamma)
  \prod_{i=1}^n z_{\boldsymbol s}(\gamma_i)
\end{equation}
converges normally on the closed polydisc and equals
\(\log\Xi_{\mathscr P_0}(z_{\boldsymbol s})\).  Every mixed derivative may be taken term by term.  For a multi-index
\(\alpha\in\mathbb N_0^m\),
\begin{align}
\label{eq:appC-source-derivative-formula}
 \partial^{\alpha}\mathcal L_{\mathscr P_0}(\boldsymbol s)
 &=\sum_{n\ge1}\frac1{n!}
  \sum_{\boldsymbol\gamma\in\mathscr P_0^n}
  \phi^T(\boldsymbol\gamma)
 \sum_{\alpha_1+\cdots+\alpha_n=\alpha}
 \frac{\alpha!}{\alpha_1!\cdots\alpha_n!}
 \prod_{i=1}^n
 \partial^{\alpha_i}z_{\boldsymbol s}(\gamma_i).
\end{align}
The differentiated series converges normally on every smaller closed polydisc.
\end{theorem}

\begin{proof}
Replacing every activity by its supremum \(\widehat z\) in the absolute value of \eqref{eq:appC-source-cluster-series}, the bound \eqref{eq:appC-log-absolute-bound} gives
\begin{equation}
 \sup_{\boldsymbol s\in\overline{\mathbb D}(\boldsymbol\rho)}
 \sum_{n\ge1}\frac1{n!}
 \sum_{\boldsymbol\gamma\in\mathscr P_0^n}
 |\phi^T(\boldsymbol\gamma)|
 \prod_{i=1}^n|z_{\boldsymbol s}(\gamma_i)|
 \le
 \sum_{\gamma\in\mathscr P_0}\widehat z(\gamma)e^{a(\gamma)}.
\end{equation}
Thus the Weierstrass criterion gives normal convergence.  Each summand is analytic, so the sum is analytic and agrees with the logarithm by \cref{thm:kp-app}.

Fix a strictly smaller closed polydisc.  Cauchy's integral formula on a product of circles contained in the larger polydisc bounds every derivative of every finite product by a constant, depending only on the distance between the two polydisc boundaries and on \(\alpha\), times the supremum of that product on the larger polydisc.  The same absolute cluster majorant therefore dominates the differentiated series.  Termwise differentiation is valid, and repeated use of the Leibniz rule gives \eqref{eq:appC-source-derivative-formula}.
\end{proof}

\begin{proposition}[Differentiable interpolation bound]
\label{prop:appC-interpolation-bound}
Let \(t\mapsto z_t(\gamma)\) be continuously differentiable for
\(0\le t\le1\).  Suppose that the activities \(z_t\) satisfy the Koteck\'y-Preiss condition with one function \(a\), uniformly in \(t\).  Then
\begin{equation}
\label{eq:appC-log-derivative-bound}
 \left|\frac{d}{dt}\log\Xi_{\mathscr P_0}(z_t)\right|
 \le
 \sum_{\gamma\in\mathscr P_0}
 |\dot z_t(\gamma)|e^{a(\gamma)}.
\end{equation}
Consequently,
\begin{equation}
\label{eq:appC-log-stability}
 \left|\log\frac{\Xi_{\mathscr P_0}(z_1)}
                         {\Xi_{\mathscr P_0}(z_0)}\right|
 \le
 \int_0^1
 \sum_{\gamma\in\mathscr P_0}
 |\dot z_t(\gamma)|e^{a(\gamma)}\,dt.
\end{equation}
\end{proposition}

\begin{proof}
Differentiate the absolutely convergent connected series.  By symmetry of the Ursell coefficient, the \(n\) possible differentiated factors give
\begin{align}
 \frac{d}{dt}\log\Xi_{\mathscr P_0}(z_t)
 &=\sum_{\gamma_1\in\mathscr P_0}\dot z_t(\gamma_1)
   \sum_{n\ge1}\frac1{(n-1)!}
   \sum_{\gamma_2,\ldots,\gamma_n\in\mathscr P_0}
   \phi^T(\gamma_1,\ldots,\gamma_n)
   \prod_{i=2}^n z_t(\gamma_i).
\end{align}
Taking absolute values and applying \eqref{eq:kp-anchored-bound} proves
\eqref{eq:appC-log-derivative-bound}.  Integration in \(t\) gives
\eqref{eq:appC-log-stability}; the logarithms are the analytic branches supplied by \cref{thm:kp-app}.
\end{proof}

The derivatives of a logarithm are truncated correlations whenever the source is introduced through the exponential of observables.  The following formulation isolates the only facts needed for geometric decay.

\begin{definition}[Geometric polymer system]
\label{def:appC-geometric-system}
Let \((\mathbb X,d)\) be a metric space.  A geometric polymer system is an abstract polymer system together with a finite nonempty support
\(\operatorname{supp}\gamma\subset\mathbb X\) and a size
\(s(\gamma)\ge1\) such that, for fixed constants \(r_0,c_0\ge0\),
\begin{equation}
\label{eq:appC-geometric-assumptions}
 \gamma\not\sim\eta
 \Longrightarrow
 d(\operatorname{supp}\gamma,
   \operatorname{supp}\eta)\le r_0,
 \qquad
 \operatorname{diam}(\operatorname{supp}\gamma)
 \le c_0s(\gamma).
\end{equation}
\end{definition}

\begin{lemma}[Distance controlled by total polymer size]
\label{lem:cluster-distance-size}
Let \(A,B\subset\mathbb X\) be nonempty, and let \(r_s\ge0\).  Suppose that a cluster contains a polymer \(\gamma_A\) with
\(d(\operatorname{supp}\gamma_A,A)\le r_s\) and a polymer
\(\gamma_B\) with
\(d(\operatorname{supp}\gamma_B,B)\le r_s\).  Then
\begin{equation}
\label{eq:cluster-size-lower}
 \bigl(d(A,B)-2r_s\bigr)_+
 \le (c_0+r_0)\sum_{\gamma\text{ in the cluster}}s(\gamma).
\end{equation}
For \(c_0+r_0>0\) this gives the lower bound \((d(A,B)-2r_s)_+/(c_0+r_0)\) on the total size.  For \(c_0+r_0=0\) it gives \(d(A,B)\le2r_s\).
\end{lemma}

\begin{proof}
Choose a simple incompatibility path
\(\gamma_0=\gamma_A,\gamma_1,\ldots,\gamma_k=\gamma_B\)
inside the connected incompatibility graph of the cluster.  Select points of consecutive supports whose distances are at most \(r_0\), and connect the entrance and exit points within each support.  The two source distances need not be attained.  For any \(\epsilon>0\), choose the two source-to-support pairs with distances at most \(r_s+\epsilon\).  The triangle inequality followed by \(\epsilon\downarrow0\) gives
\begin{equation}
 d(A,B)
 \le
 2r_s+
 \sum_{j=0}^{k}
 \operatorname{diam}(\operatorname{supp}\gamma_j)
 +kr_0.
\end{equation}
Because every size is at least one, \(k\le\sum_{j=0}^{k}s(\gamma_j)\).  Using the diameter bound in \eqref{eq:appC-geometric-assumptions},
\begin{equation}
 d(A,B)
 \le
 2r_s+(c_0+r_0)
 \sum_{j=0}^{k}s(\gamma_j).
\end{equation}
The sum over the entire cluster is no smaller than the sum along the path.  Rearrangement proves \eqref{eq:cluster-size-lower}.
\end{proof}

\begin{theorem}[Source-uniform exponential clustering]
\label{thm:appC-source-clustering}
Take \(A,B,r_s\) as in \cref{lem:cluster-distance-size}, and let \(\rho_A,\rho_B>0\).  Let \(z_{u,v}(\gamma)\) be analytic on a neighborhood of the closed bidisc given by \(|u|\le\rho_A\) and
\(|v|\le\rho_B\).  Assume that \(z_{u,v}(\gamma)\) is independent of
\(u\) unless
\(d(\operatorname{supp}\gamma,A)\le r_s\), and independent of \(v\) unless
\(d(\operatorname{supp}\gamma,B)\le r_s\).  Let \(\mu>0\), define
\begin{equation}
\label{eq:appC-weighted-source-majorant}
 \widehat z_\mu(\gamma)
 =e^{\mu s(\gamma)}
  \sup_{|u|\le\rho_A,\,|v|\le\rho_B}
  |z_{u,v}(\gamma)|,
\end{equation}
and suppose that \(\widehat z_\mu\) satisfies the Koteck\'y-Preiss condition with a function \(a\).  Put
\begin{equation}
\label{eq:appC-source-mass}
 M_A
 =\sum_{\substack{\gamma:\,
 d(\operatorname{supp}\gamma,A)\le r_s}}
 \widehat z_\mu(\gamma)e^{a(\gamma)},
 \qquad
 M_B
 =\sum_{\substack{\gamma:\,
 d(\operatorname{supp}\gamma,B)\le r_s}}
 \widehat z_\mu(\gamma)e^{a(\gamma)}.
\end{equation}
Put \(R\equiv c_0+r_0\) and define
\begin{equation}
 D_\mu(d)\equiv
 \begin{cases}
   \exp\{-\mu(d-2r_s)_+/R\},& R>0,\\
   \mathbf 1_{\{d\le2r_s\}},& R=0.
 \end{cases}
\end{equation}
If the two source masses are finite, then for every finite volume \(\mathscr P_0\) in \eqref{eq:polymer-partition-app}, using the connected expansion for the logarithm,
\begin{equation}
\label{eq:appC-source-clustering}
 \left|
 \left.\frac{\partial^2}{\partial u\,\partial v}
 \log\Xi(z_{u,v})\right|_{u=v=0}
 \right|
 \le
 \frac{\min(M_A,M_B)}{\rho_A\rho_B}
 D_\mu\bigl(d(A,B)\bigr).
\end{equation}
\end{theorem}

\begin{proof}
By \cref{thm:source-diff-app}, the mixed derivative is the termwise derivative of the connected cluster expansion.  A differentiated cluster contributes only if it contains at least one polymer whose activity depends on \(u\) and at least one polymer whose activity depends on \(v\).  Cauchy's formula on the bidisc yields, for the activity product of every such cluster,
\begin{equation}
 \left|
 \left.\partial_u\partial_v
 \prod_{i=1}^n z_{u,v}(\gamma_i)
\right|_{u=v=0}
 \right|
 \le
 \frac1{\rho_A\rho_B}
 \sup_{|u|\le\rho_A,|v|\le\rho_B}
 \prod_{i=1}^n|z_{u,v}(\gamma_i)|.
\end{equation}
If \(R=0\) and \(d(A,B)>2r_s\), \cref{lem:cluster-distance-size} excludes every contributing cluster, so the derivative vanishes.  In the remaining cases the total size is at least
\begin{equation}
 L(A,B)\equiv
 \begin{cases}
 (d(A,B)-2r_s)_+/R,& R>0,\\
 0,& R=0,\ d(A,B)\le2r_s.
 \end{cases}
\end{equation}
Therefore
\begin{equation}
 \sup_{u,v}\prod_i|z_{u,v}(\gamma_i)|
 \le e^{-\mu L(A,B)}
      \prod_i\widehat z_\mu(\gamma_i).
\end{equation}
Every contributing cluster has at least one \(u\)-sensitive vertex.  Bounding its contribution by the sum over all choices of such a vertex converts \(1/n!\) into \(1/(n-1)!\).  Rooting at that vertex, applying \eqref{eq:kp-anchored-bound} to the weighted majorant and extending the nonnegative sum to all labels gives the upper bound
\begin{equation}
 \sum_{\gamma:
 d(\operatorname{supp}\gamma,A)\le r_s}
 \widehat z_\mu(\gamma)e^{a(\gamma)}=M_A.
\end{equation}
This proves \eqref{eq:appC-source-clustering} with \(M_A\); rooting instead at a \(v\)-sensitive vertex gives the bound with \(M_B\), and taking the smaller completes the proof.
\end{proof}

When
\begin{equation}
 \Xi(u,v)=\frac{1}{Z}
 \int e^{uF+vG}\,d\nu,
\end{equation}
the derivative on the left of \eqref{eq:appC-source-clustering} is
\(\langle FG\rangle-\langle F\rangle\langle G\rangle\).  Thus the theorem gives a common exponential clustering exponent once a source-uniform weighted activity estimate has been proved. 
Let the underlying metric space be \(\mathbb Z^d\), and let translations act on polymers so that
\(\operatorname{supp}(\tau_x\gamma)=x+\operatorname{supp}\gamma\), incompatibility is translation invariant, and \(z(\tau_x\gamma)=z(\gamma)\).  For a finite \(\Lambda\subset\mathbb Z^d\), let
\(\mathscr P_\Lambda\) be the polymers whose supports are contained in \(\Lambda\).  The support of an ordered cluster
\(\boldsymbol\gamma=(\gamma_1,\ldots,\gamma_n)\) is
\begin{equation}
\label{eq:appC-cluster-support}
 S(\boldsymbol\gamma)
 =\bigcup_{i=1}^n\operatorname{supp}\gamma_i.
\end{equation}

\Dtopic{technical.54}{Pressure and thermodynamic limits}
\begin{definition}[Van Hove sequence]
\label{def:appC-van-Hove}
For a finite \(\Lambda\subset\mathbb Z^d\) and \(R\ge0\), define
\begin{equation}
\label{eq:appC-inner-boundary}
 \partial_R\Lambda
 =\{x\in\Lambda:d(x,\mathbb Z^d\setminus\Lambda)\le R\}.
\end{equation}
A sequence of finite sets \(\Lambda_N\uparrow\mathbb Z^d\) is a van Hove sequence when
\begin{equation}
\label{eq:appC-van-Hove}
 \lim_{N\to\infty}
 \frac{|\partial_R\Lambda_N|}{|\Lambda_N|}=0
 \qquad\text{for every fixed }R<\infty.
\end{equation}
\end{definition}

\begin{lemma}[Diameter of a connected cluster support]
\label{lem:appC-cluster-diameter}
In a geometric polymer system satisfying \eqref{eq:appC-geometric-assumptions}, every cluster with connected incompatibility graph satisfies
\begin{equation}
\label{eq:appC-cluster-diameter}
 \operatorname{diam}S(\boldsymbol\gamma)
 \le(c_0+r_0)\sum_{i=1}^n s(\gamma_i).
\end{equation}
\end{lemma}

\begin{proof}
Choose two points in the cluster support and polymers containing them.  A path between the corresponding vertices of the incompatibility graph gives, by the same concatenation argument as in \cref{lem:cluster-distance-size}, an upper bound by the sum of the diameters of the polymers on the path plus \(r_0\) for each incompatibility step.  Since every size is at least one, the number of steps is no greater than the sum of the sizes along the path.  The diameter bound in \eqref{eq:appC-geometric-assumptions} therefore gives \eqref{eq:appC-cluster-diameter}.
\end{proof}

\begin{theorem}[Existence and formula for the pressure]
\label{thm:appC-pressure}
Assume the Koteck\'y-Preiss criterion and the local summability condition
\begin{equation}
\label{eq:appC-local-root-sum}
 \sum_{\gamma:\,0\in\operatorname{supp}\gamma}
 |z(\gamma)|e^{a(\gamma)}<\infty.
\end{equation}
For every van Hove sequence \(\Lambda_N\uparrow\mathbb Z^d\),
\begin{equation}
\label{eq:appC-pressure-limit}
 p(z)=\lim_{N\to\infty}
 \frac1{|\Lambda_N|}\log\Xi_{\mathscr P_{\Lambda_N}}(z)
\end{equation}
exists and is independent of the sequence.  It is given by the absolutely convergent series
\begin{equation}
\label{eq:appC-pressure-series}
 p(z)
 =\sum_{n\ge1}\frac1{n!}
  \sum_{\boldsymbol\gamma\in\mathscr P^n}
  \frac{\mathbf1_{\{0\in S(\boldsymbol\gamma)\}}}
       {|S(\boldsymbol\gamma)|}
  \phi^T(\boldsymbol\gamma)
  \prod_{i=1}^n z(\gamma_i).
\end{equation}
\end{theorem}

\begin{proof}
Absolute convergence follows by discarding the denominator and using
\begin{equation}
 \mathbf1_{\{0\in S(\boldsymbol\gamma)\}}
 \le\sum_{j=1}^n
 \mathbf1_{\{0\in\operatorname{supp}\gamma_j\}}.
\end{equation}
Symmetry of the summand converts the sum over the marked index into an anchored cluster sum.  Hence the absolute value of \eqref{eq:appC-pressure-series} is bounded by
\begin{equation}
 \sum_{\gamma:\,0\in\operatorname{supp}\gamma}
 |z(\gamma)|e^{a(\gamma)},
\end{equation}
which is finite by \eqref{eq:appC-local-root-sum}.

For finite \(\Lambda\), the connected expansion can be written without restricting the summation variables by inserting the support indicator:
\begin{equation}
\label{eq:appC-finite-pressure-expansion}
 \log\Xi_{\mathscr P_\Lambda}(z)
 =\sum_{n\ge1}\frac1{n!}
  \sum_{\boldsymbol\gamma\in\mathscr P^n}
  \phi^T(\boldsymbol\gamma)
  \prod_{i=1}^n z(\gamma_i)
  \mathbf1_{\{S(\boldsymbol\gamma)\subset\Lambda\}}.
\end{equation}
Since every cluster support is nonempty,
\begin{equation}
 \mathbf1_{\{S\subset\Lambda\}}
 =\sum_{x\in\Lambda}
  \frac{\mathbf1_{\{x\in S\}}}{|S|}
  \mathbf1_{\{S\subset\Lambda\}}.
\end{equation}
Translation invariance allows the inner cluster sum attached to a site \(x\) to be translated to a sum over clusters whose support contains the origin and whose translate by \(x\) is contained in \(\Lambda\).  For each fixed cluster, this containment holds for every \(x\) outside an inner boundary of width equal to the cluster diameter.  The van Hove property therefore implies that the fraction of admissible translates tends to one.

The absolute convergence of \eqref{eq:appC-pressure-series}, established in the first paragraph of the proof, supplies a summable majorant independent of \(N\).  Dominated convergence may consequently be applied directly to the countable cluster series.  It gives \eqref{eq:appC-pressure-limit} and identifies the limit with \eqref{eq:appC-pressure-series}.  Since only the van Hove property was used, the limit is independent of the chosen sequence.
\end{proof}

\begin{corollary}[Boundary-condition independence of local source derivatives]
\label{cor:appC-boundary-independence}
Consider a geometric polymer system as in
\cref{def:appC-geometric-system}, with symmetric reflexive incompatibility.
Write \(D\equiv c_0+r_0\). Fix a finite source region \(A\), source radii
\(\rho_j>0\) for \(1\le j\le m\), and \(\mu>0\). Put
\(A_R\equiv\bigcup_{x\in A}\overline B(x,R)\).
Let \(z_{\boldsymbol t},w_{\boldsymbol t}\) be activities on finite label
sets \(S,T\), respectively, extended by zero elsewhere.
Each activity is analytic on a neighborhood of
\(\overline{\mathbb D}(\boldsymbol\rho)\) and independent of the source
when its support misses \(A\). Suppose common nonnegative functions
\(u,a\) satisfy, throughout this polydisc,
\begin{align*}
 e^{\mu s(\gamma)}
 \max\{|z_{\boldsymbol t}(\gamma)|,|w_{\boldsymbol t}(\gamma)|\}
 &\le u(\gamma),\\
 \sum_{\eta\,\not\sim\,\gamma}u(\eta)e^{a(\eta)}
 &\le a(\gamma),\\
 M_A\equiv \sum_{\gamma:\,\operatorname{supp}\gamma\cap A\ne\varnothing}
 u(\gamma)e^{a(\gamma)}&<\infty.
\end{align*}
Suppose the two activities agree on this polydisc for every
\(\gamma\) with \(\operatorname{supp}\gamma\subset A_R\), where \(R\ge0\).
Let \(\mathcal L_S^z,\mathcal L_T^w\) denote the connected logarithms
of the two partition functions. For every multi-index \(\alpha\)
of positive order and \(D>0\),
\begin{equation}
 \left|\partial^\alpha\mathcal L_S^z(0)
       -\partial^\alpha\mathcal L_T^w(0)\right|
 \le 2M_A\left(\prod_{j=1}^m\frac{\alpha_j!}{\rho_j^{\alpha_j}}\right)
 e^{-\mu R/D}.
\end{equation}
For \(D=0\) the derivatives coincide.

Consider two sequences of such specifications with the same
\(A,\boldsymbol\rho,\mu,u,a\). If for every \(R\ge0\) there is \(N_R\)
such that the above collar agreement holds between the first sequence
at index \(n\) and the second at index \(k\) for all \(n,k\ge N_R\),
the derivatives converge to a common limit. This includes local truncated
correlations represented by these derivatives.

For convergence alone, one may take \(\mu=0\) and require, for each
label \(\gamma\), agreement throughout the polydisc for all
\(n,k\ge N_\gamma\).
\end{corollary}

\begin{proof}
By \cref{thm:kp-app,thm:source-diff-app}, the connected logarithms
converge normally and may be differentiated term by term at the origin.
Their exponentials are the partition functions. Any other continuous
local logarithm differs by a constant near the origin and therefore
gives the same positive-order derivatives.

Extend both families by zero to \(S\cup T\). A tuple contributing to the
difference must have one support meeting \(A\), since otherwise both
products are constant in the source. It must have a support leaving
\(A_R\), since otherwise the products agree. The two supports may
belong to the same polymer. For nonzero Ursell coefficient the
incompatibility graph is connected. Taking one point in \(A\) and
another outside \(A_R\) in the cluster support gives, by
\cref{lem:appC-cluster-diameter},
\begin{equation}
 R<\operatorname{diam} S(\boldsymbol\gamma)
 \le D\sum_i s(\gamma_i).
\end{equation}
This is impossible if \(D=0\). Otherwise the modulus of each activity
product is bounded on the polydisc by
\(e^{-\mu R/D}\prod_i u(\gamma_i)\). The product Cauchy formula
multiplies this bound by \(\prod_j\alpha_j!/\rho_j^{\alpha_j}\)
for the derivative at zero, and comparison of the two products
contributes the factor two. To sum the remaining weights, mark a
vertex whose support meets \(A\). Summing over all such choices
bounds the indicator of a meeting from above. By symmetry and
\eqref{eq:kp-anchored-bound},
\begin{align*}
 &\sum_{n\ge1}\frac1{n!}
 \sum_{\substack{\boldsymbol\gamma\in\mathscr P^n\\
 S(\boldsymbol\gamma)\cap A\ne\varnothing}}
 |\phi^T(\boldsymbol\gamma)|\prod_i u(\gamma_i)\\
 &\quad\le \sum_{\gamma:\,\operatorname{supp}\gamma\cap A\ne\varnothing}
 u(\gamma)e^{a(\gamma)}=M_A .
\end{align*}
This proves the estimate. At fixed \(R\), comparing two late terms
of the first sequence with a single late term of the second gives
twice the displayed bound. Letting \(R\to\infty\) proves convergence,
and the comparison gives equality of the limits. For \(D=0\) both
tails are already constant at \(R=0\).

When \(\mu=0\), the same summable majorant for tuples meeting \(A\)
bounds each differentiated series after multiplication by the Cauchy
factor. Each finite tuple has the same eventual contribution in
both sequences by labelwise agreement. Dominated convergence gives
the common limit.
\end{proof}
The abstract gas arises exactly from a large class of local high-temperature expansions.

\Dtopic{technical.55}{Local polymer representations and the string tension}
\begin{definition}[Local factor system]
\label{def:appC-local-factor-system}
Let \(E\) and \(P\) be finite sets.  For every \(e\in E\), let
\((\Omega_e,\mu_e)\) be a probability space, and put
\((\Omega,\mu)=\prod_{e\in E}(\Omega_e,\mu_e)\).  For every
\(p\in P\), let \(E(p)\subset E\) be nonempty and let
\(u_p\in L^\infty(\prod_{e\in E(p)}\Omega_e)\).  The dependency graph on \(P\) joins \(p\) and \(q\) when
\(E(p)\cap E(q)\ne\varnothing\).  A polymer is a nonempty connected subset of that graph, and two polymers are incompatible when their union is connected.
\end{definition}

For a polymer \(X\subset P\), let \(E(X)=\bigcup_{p\in X}E(p)\) and define
\begin{equation}
\label{eq:appC-local-activity}
 z(X)
 =\int_{\prod_{e\in E(X)}\Omega_e}
  \prod_{p\in X}u_p\,
  \prod_{e\in E(X)}d\mu_e.
\end{equation}

\begin{theorem}[Exact local-factor polymer identity]
\label{thm:appC-local-factor-polymerization}
The partition function
\begin{equation}
\label{eq:appC-local-factor-Z}
 Z=\int_\Omega\prod_{p\in P}(1+u_p)\,d\mu
\end{equation}
satisfies the exact identity
\begin{equation}
\label{eq:appC-local-factor-polymer-gas}
 Z
 =\sum_{\substack{\Gamma\text{ compatible family}\\
                   \text{of connected subsets of }P}}
  \prod_{X\in\Gamma}z(X).
\end{equation}
Moreover,
\begin{equation}
\label{eq:appC-local-activity-bound}
 |z(X)|\le\prod_{p\in X}\|u_p\|_\infty.
\end{equation}
\end{theorem}

\begin{proof}
Expand the product in \eqref{eq:appC-local-factor-Z}:
\begin{equation}
 Z=\sum_{S\subset P}\int_\Omega\prod_{p\in S}u_p\,d\mu.
\end{equation}
Decompose \(S\) uniquely into the connected components
\(X_1,\ldots,X_k\) of the dependency graph.  Distinct components have disjoint variable sets, because an intersection
\(E(X_i)\cap E(X_j)\ne\varnothing\) would produce an edge between the components.  Product structure of \(\mu\) therefore gives
\begin{equation}
 \int_\Omega\prod_{p\in S}u_p\,d\mu
 =\prod_{j=1}^k
  \int\prod_{p\in X_j}u_p\,d\mu
 =\prod_{j=1}^k z(X_j).
\end{equation}
The connected components form a compatible polymer family, and every compatible family arises from its union.  This proves \eqref{eq:appC-local-factor-polymer-gas}.  Since the measures are normalized, taking absolute values inside the integral gives \eqref{eq:appC-local-activity-bound}.
\end{proof}

An explicit convergence domain follows from a connected-animal count.

\begin{lemma}[Connected-set count]
\label{lem:appC-animal-count}
Let \(\mathcal G\) be a finite graph of maximum degree \(\Delta\).  Set
\begin{equation}
\label{eq:appC-animal-constant}
 A_\Delta=\max\{1,\Delta^2\}.
\end{equation}
The number of connected vertex sets of cardinality \(n\) containing a fixed vertex is at most
\begin{equation}
\label{eq:appC-animal-count}
 A_\Delta^{n-1}.
\end{equation}
\end{lemma}

\begin{proof}
Fix a total order on the edges.  For each connected set \(X\) containing the root, choose its least spanning tree in that order and perform the deterministic depth-first traversal beginning at the root.  The traversal has length \(2(n-1)\) and visits exactly the vertices of \(X\); hence \(X\) is recovered as the set of visited vertices.  The assignment of \(X\) to its traversal is therefore injective.  At each step a walk has at most \(\Delta\) choices, so for \(\Delta\ge1\) the number of possible traversals is at most \(\Delta^{2(n-1)}\).  When \(\Delta=0\), only \(n=1\) occurs.  Both cases are covered by \eqref{eq:appC-animal-count}.
\end{proof}

\begin{theorem}[Explicit high-temperature Koteck\'y-Preiss domain]
\label{thm:appC-explicit-local-KP}
Assume that the dependency graph has maximum degree \(\Delta\) and
\begin{equation}
\label{eq:appC-uniform-local-factor}
 \|u_p\|_\infty\le\vartheta
 \qquad(p\in P).
\end{equation}
Let \(\alpha>0\).  If
\begin{equation}
\label{eq:appC-explicit-KP-domain}
 A_\Delta\vartheta e^\alpha<1,
 \qquad
 (\Delta+1)
 \frac{\vartheta e^\alpha}
      {1-A_\Delta\vartheta e^\alpha}
 \le\alpha,
\end{equation}
then the activities \eqref{eq:appC-local-activity} satisfy the Koteck\'y-Preiss condition with
\begin{equation}
\label{eq:appC-linear-a}
 a(X)=\alpha|X|.
\end{equation}
\end{theorem}

\begin{proof}
The activity bound and \cref{lem:appC-animal-count} imply that, for a fixed cell \(p\),
\begin{equation}
\label{eq:appC-anchored-animal-sum}
 \sum_{\substack{Y\text{ polymer}\\p\in Y}}
 |z(Y)|e^{\alpha|Y|}
 \le
 \sum_{n\ge1}A_\Delta^{n-1}
  (\vartheta e^\alpha)^n
 =\frac{\vartheta e^\alpha}
       {1-A_\Delta\vartheta e^\alpha}.
\end{equation}
A polymer \(Y\) is incompatible with \(X\) only if it contains a cell equal or adjacent to a cell of \(X\).  The number of such anchor cells is at most
\((\Delta+1)|X|\).  Therefore
\begin{equation}
 \sum_{Y:Y\not\sim X}|z(Y)|e^{\alpha|Y|}
 \le
 (\Delta+1)|X|
 \frac{\vartheta e^\alpha}
      {1-A_\Delta\vartheta e^\alpha}
 \le\alpha|X|=a(X),
\end{equation}
which is the required criterion.
\end{proof}

\begin{corollary}[Wilson plaquette polymer expansion]
\label{cor:appC-Wilson-polymer}
Let \(G\) be a compact group and let
\(\varrho:G\to U(D)\) be a faithful finite-dimensional representation.  For
\(\beta\ge0\), define
\begin{equation}
\label{eq:appC-Wilson-weight}
 w_\beta(g)
 =\exp\left\{\frac\beta D\operatorname{Re}\chi_\varrho(g)\right\}.
\end{equation}
Then
\begin{equation}
\label{eq:appC-Wilson-character}
 w_\beta(g)
 =\sum_{\lambda\in\widehat G}a_\lambda(\beta)\chi_\lambda(g),
 \qquad a_\lambda(\beta)\ge0,
\end{equation}
with
\begin{equation}
\label{eq:appC-Wilson-dimension-sum}
 \sum_{\lambda\in\widehat G}d_\lambda a_\lambda(\beta)
 \le e^\beta.
\end{equation}
Writing
\begin{equation}
\label{eq:appC-Wilson-normalized}
 \frac{w_\beta(g)}{a_{\mathbf1}(\beta)}
 =1+u_\beta(g),
 \qquad
 \vartheta(\beta)
 =\sum_{\lambda\ne\mathbf1}
 d_\lambda\frac{a_\lambda(\beta)}{a_{\mathbf1}(\beta)},
\end{equation}
one has
\begin{equation}
\label{eq:appC-Wilson-u-bound}
 \|u_\beta\|_\infty\le\vartheta(\beta)
 \le e^\beta-1.
\end{equation}
On a finite \(d\)-dimensional hypercubic lattice, the normalized Wilson partition function is therefore the polymer gas of \cref{thm:appC-local-factor-polymerization}.  The explicit criterion \eqref{eq:appC-explicit-KP-domain} applies with
\begin{equation}
\label{eq:appC-plaquette-degree}
 \Delta_d=4(2d-3)
\end{equation}
and \(\vartheta=\vartheta(\beta)\).
\end{corollary}

\begin{proof}
Expanding the exponential gives
\begin{equation}
 w_\beta(g)
 =\sum_{m,n\ge0}
 \frac1{m!n!}
 \left(\frac\beta{2D}\right)^{m+n}
 \chi_{\varrho^{\otimes m}\otimes
       \overline\varrho^{\otimes n}}(g).
\end{equation}
Decomposition of each tensor product into irreducibles gives nonnegative coefficients \(a_\lambda(\beta)\).  The sum of the dimensions of the irreducible constituents, counted with multiplicity, is \(D^{m+n}\), and therefore
\begin{equation}
 \sum_\lambda d_\lambda a_\lambda(\beta)
 \le
 \sum_{m,n\ge0}
 \frac{(\beta/2)^{m+n}}{m!n!}
 =e^\beta.
\end{equation}
The trivial coefficient contains the term \(m=n=0\), so
\(a_{\mathbf1}(\beta)\ge1\).  Since \(|\chi_\lambda(g)|\le d_\lambda\),
\begin{equation}
 \|u_\beta\|_\infty
 \le\vartheta(\beta)
 \le\frac{e^\beta-a_{\mathbf1}(\beta)}
          {a_{\mathbf1}(\beta)}
 \le e^\beta-1.
\end{equation}
Every plaquette factor depends only on the four links in its boundary.  Two plaquettes are dependent only if they share a link.  Each of the four links of a plaquette belongs to at most \(2(d-1)\) plaquettes, so the number of other plaquettes sharing one of those links is at most
\(4(2(d-1)-1)=4(2d-3)\).  The local-factor theorem and the explicit Koteck\'y-Preiss criterion now apply.  This derivation has already summed the complete irreducible representation content.  The equivalent spin-network resolution of the Haar integrals follows from Peter-Weyl theory and orthogonal projection onto invariant tensors.  Strong-coupling applications to lattice gauge theory are treated classically in \cite{r12,r13}.
\end{proof} 
The same anchored bound controls ratios of partition functions produced by local defects.

\begin{theorem}[Defect interpolation]
\label{thm:appC-defect-interpolation}
Let \(t\mapsto z_t^C\) be a continuously differentiable family of polymer activities, indexed by a finite geometric object \(C\), and suppose that the Koteck\'y-Preiss criterion holds uniformly in \(t\) with one function \(a\).  Let \(S_C\) be a finite spanning set for \(C\).  Assume that there are constants \(q_A,q_P\ge0\), independent of \(C\), such that
\begin{equation}
\label{eq:appC-defect-derivative}
 \sum_\gamma
 |\partial_t z_t^C(\gamma)|e^{a(\gamma)}
 \le q_A|S_C|+q_P|C|
 \qquad(0\le t\le1).
\end{equation}
Suppose that a defect observable has the exact representation
\begin{equation}
\label{eq:appC-defect-ratio}
 \langle W(C)\rangle
 =\exp\{-\kappa|S_C|+\tau_0|C|\}
  \frac{\Xi(z_1^C)}{\Xi(z_0^C)}.
\end{equation}
Then
\begin{equation}
\label{eq:area-perimeter}
 |\langle W(C)\rangle|
 \le
 \exp\{-(\kappa-q_A)|S_C|
       +(\tau_0+q_P)|C|\}.
\end{equation}
If \(\kappa>q_A\), this is an area law with an explicit perimeter correction.
\end{theorem}

\begin{proof}
The uniform Koteck\'y-Preiss condition implies that both partition functions in \eqref{eq:appC-defect-ratio} are nonzero and fixes compatible analytic logarithms along the interpolation.  By \cref{prop:appC-interpolation-bound},
\begin{equation}
 \left|
 \log\frac{\Xi(z_1^C)}{\Xi(z_0^C)}
 \right|
 \le
 \int_0^1
 \sum_\gamma
 |\partial_tz_t^C(\gamma)|e^{a(\gamma)}\,dt
 \le q_A|S_C|+q_P|C|.
\end{equation}
Taking the real part of the logarithm, exponentiating, and multiplying by the explicit reference factor in \eqref{eq:appC-defect-ratio} gives \eqref{eq:area-perimeter}.
\end{proof}

\begin{corollary}[Uniform string-tension lower bound]
\label{cor:appC-string-tension}
Under the hypotheses of \cref{thm:appC-defect-interpolation}, the lattice string tension defined by the coefficient of \(|S_C|\) in the exponential upper bound satisfies
\begin{equation}
\label{eq:appC-string-tension}
 \sigma_{\mathrm{lat}}\ge\kappa-q_A.
\end{equation}
At this area coefficient the right-hand side of \eqref{eq:area-perimeter} admits no perimeter-independent prefactor exactly when \(\tau_0+q_P>0\) and the perimeters are unbounded.  For the observable itself, a bound
\begin{equation}
 |\langle W(C)\rangle|\le K e^{-(\kappa-q_A)|S_C|}
\end{equation}
holds uniformly if and only if
\begin{equation}
 e^{\tau_0|C|-q_A|S_C|}
 \left|\frac{\Xi(z_1^C)}{\Xi(z_0^C)}\right|\le K
\end{equation}
uniformly.  Along a sequence with positive areas and \(|C|/|S_C|\to0\), every \(\sigma<\kappa-q_A\) gives the eventual bound
\(\left|\langle W(C)\rangle\right|\le e^{-\sigma|S_C|}\).
\end{corollary}

\begin{proof}
The area coefficient in \eqref{eq:area-perimeter} is \(\kappa-q_A\).  Dividing its right-hand side by \(e^{-(\kappa-q_A)|S_C|}\) leaves \(e^{(\tau_0+q_P)|C|}\).  This factor is bounded by one for \(\tau_0+q_P\le0\).  For positive coefficient it is unbounded exactly when \(|C|\) is unbounded.  Dividing the absolute value in the exact identity \eqref{eq:appC-defect-ratio} by the same area factor gives the criterion for the observable.  Finally, when \(|C|/|S_C|\to0\), one eventually has
\((\tau_0+q_P)|C|/|S_C|<\kappa-q_A-\sigma\).
Substitution in \eqref{eq:area-perimeter} proves the last assertion.
\end{proof}

The defect theorem is purely combinatorial once the exact interpolation
\eqref{eq:appC-defect-ratio} and the derivative bound
\eqref{eq:appC-defect-derivative} have been established.  In non-Abelian lattice gauge theory those inputs require the full representation and intertwiner analysis, including the boundary flux carried by the loop.  A continuum Wilson loop is additionally a singular composite observable and requires its own perimeter and cusp renormalization.

\section{Spectral multipliers, locality and multiscale decompositions}
\label{app:spectral-multipliers-expanded}
\bookmark[level=1,dest=appendix.S]{Appendix S. Spectral multipliers, locality and multiscale decompositions}
\label{app:multipliers}

The functional calculus of a nonnegative lattice operator enters the analysis in several logically distinct ways.  Laplace-transform representations preserve positivity in the Hilbert-space operator order.  Weighted resolvent estimates provide off-diagonal decay for holomorphic and smooth spectral multipliers.  Polynomial approximation produces operators of exact finite propagation.  Heat-time partitions yield positive multiscale decompositions, although without an additional finite-range theorem the resulting pieces retain exponentially small or rapidly decaying tails.  Zeta functions and regularized determinants encode spectral information only after the operator has been constructed; they do not create an interacting measure, reflection positivity, or a physical spectral gap.  The purpose of this appendix is to prove these statements in a form that can be applied directly to finite lattice gauge fluctuation operators and to state precisely the continuum elliptic input needed for zeta regularization. 
Let \((X,d)\) be a finite metric space.  For each \(x\in X\), let \(\mathscr V_x\) be a finite-dimensional complex Hilbert space, and define
\begin{equation}
\label{eq:appD-Hilbert-space}
 \mathscr H_X=\bigoplus_{x\in X}\mathscr V_x,
 \qquad
 \langle u,v\rangle_{\mathscr H_X}
 =\sum_{x\in X}\langle u(x),v(x)\rangle_{\mathscr V_x}.
\end{equation}
For \(E\subset X\), the orthogonal projection onto the fibers over \(E\) is denoted by \(\mathbf 1_E\).  Every operator \(H\in\mathcal B(\mathscr H_X)\) has a block kernel \(H(x,y)\in\mathcal B(\mathscr V_y,\mathscr V_x)\) determined by
\begin{equation}
\label{eq:appD-block-kernel}
 (Hu)(x)=\sum_{y\in X}H(x,y)u(y).
\end{equation}

\Dtopic{technical.56}{Finite propagation and resolvent locality}
\begin{definition}[Propagation and Schur bound]
\label{def:appD-propagation-Schur}
The propagation of \(H\) is
\begin{equation}
\label{eq:appD-propagation}
 \operatorname{prop}(H)
 =\inf\{R\ge0:H(x,y)=0\text{ whenever }d(x,y)>R\}.
\end{equation}
The block Schur bound of \(H\) is
\begin{equation}
\label{eq:appD-Schur-bound}
 \mathcal J(H)
 =\max\left\{
 \sup_{x\in X}\sum_{y\in X}\|H(x,y)\|,
 \sup_{y\in X}\sum_{x\in X}\|H(x,y)\|
 \right\}.
\end{equation}
Here and below, norms of block maps are operator norms.
\end{definition}

\begin{lemma}[Block Schur estimate]
\label{lem:appD-block-Schur}
Let
\begin{equation}
\label{eq:appD-row-column-bounds}
 A=\sup_x\sum_y\|H(x,y)\|,
 \qquad
 B=\sup_y\sum_x\|H(x,y)\|.
\end{equation}
Then
\begin{equation}
\label{eq:appD-Schur-estimate}
 \|H\|_{\mathcal B(\mathscr H_X)}\le\sqrt{AB}\le\mathcal J(H).
\end{equation}
\end{lemma}

\begin{proof}
For \(u\in\mathscr H_X\), put \(a_{xy}=\|H(x,y)\|\).  The Cauchy-Schwarz inequality with weights \(a_{xy}\) gives
\begin{equation}
\label{eq:appD-Schur-pointwise}
 \|(Hu)(x)\|^2
 \le
 \left(\sum_y a_{xy}\right)
 \left(\sum_y a_{xy}\|u(y)\|^2\right).
\end{equation}
Summing over \(x\) and using \eqref{eq:appD-row-column-bounds},
\begin{align}
\label{eq:appD-Schur-proof}
 \|Hu\|^2
 &\le
 A\sum_{x,y}a_{xy}\|u(y)\|^2
 =A\sum_y\left(\sum_xa_{xy}\right)\|u(y)\|^2 \\
 &\le AB\|u\|^2.
\end{align}
Taking square roots proves \eqref{eq:appD-Schur-estimate}.
\end{proof}

\begin{lemma}[Propagation under products and polynomials]
\label{lem:appD-product-propagation}
If \(A,B\in\mathcal B(\mathscr H_X)\) have finite propagation, then
\begin{equation}
\label{eq:appD-product-propagation}
 \operatorname{prop}(AB)
 \le
 \operatorname{prop}(A)+\operatorname{prop}(B).
\end{equation}
Consequently, if \(H\) has propagation at most \(R\) and \(p\) is a polynomial of degree at most \(n\), then
\begin{equation}
\label{eq:appD-polynomial-propagation}
 \operatorname{prop}(p(H))\le nR.
\end{equation}
\end{lemma}

\begin{proof}
If \((AB)(x,y)\neq0\), then there exists \(z\in X\) such that \(A(x,z)B(z,y)\neq0\).  Therefore
\begin{equation}
 d(x,y)\le d(x,z)+d(z,y)
 \le \operatorname{prop}(A)+\operatorname{prop}(B),
\end{equation}
which proves \eqref{eq:appD-product-propagation}.  Iteration yields \(\operatorname{prop}(H^k)\le kR\), and \eqref{eq:appD-polynomial-propagation} follows by linearity.
\end{proof}

Let \(\varphi:X\to\mathbb R\) be one-Lipschitz.  For \(\eta\in\mathbb R\), define the invertible multiplication operator
\begin{equation}
\label{eq:appD-weight-operator}
 (W_{\eta,\varphi}u)(x)=e^{\eta\varphi(x)}u(x).
\end{equation}
The next lemma is the finite-metric-space form of the weighted-conjugation estimate underlying the Combes-Thomas method \cite{CombesThomas1973,Davies1989}.

\begin{lemma}[Weighted conjugation]
\label{lem:appD-weighted-conjugation}
\label{lem:weighted-conjugation}
Suppose that \(H\in\mathcal B(\mathscr H_X)\) has propagation at most \(R\).  Then
\begin{equation}
\label{eq:appD-weighted-conjugation-bound}
 \left\|
 W_{\eta,\varphi}HW_{\eta,\varphi}^{-1}-H
 \right\|
 \le
 \mathcal J(H)\bigl(e^{|\eta|R}-1\bigr).
\end{equation}
\end{lemma}

\begin{proof}
The block kernel of the conjugated operator is
\begin{equation}
\label{eq:appD-conjugated-kernel}
 \left(W_{\eta,\varphi}HW_{\eta,\varphi}^{-1}\right)(x,y)
 =e^{\eta(\varphi(x)-\varphi(y))}H(x,y).
\end{equation}
Whenever \(H(x,y)\neq0\), the propagation assumption and the Lipschitz property imply
\begin{equation}
\label{eq:appD-Lipschitz-on-support}
 |\varphi(x)-\varphi(y)|\le d(x,y)\le R.
\end{equation}
Therefore
\begin{equation}
\label{eq:appD-exponential-difference}
 \left|e^{\eta(\varphi(x)-\varphi(y))}-1\right|
 \le e^{|\eta|R}-1.
\end{equation}
The row and column sums of the block-kernel difference are bounded by the right-hand side of \eqref{eq:appD-weighted-conjugation-bound}.  The block Schur estimate, \Cref{lem:appD-block-Schur}, completes the proof.
\end{proof}

\begin{theorem}[Combes-Thomas estimate]
\label{thm:appD-Combes-Thomas}
\label{prop:ct-app}
Let \(H=H^*\in\mathcal B(\mathscr H_X)\) have propagation at most \(R>0\) and Schur bound \(J=\mathcal J(H)>0\).  Let \(z\in\mathbb C\setminus\operatorname{spec}(H)\), and put
\begin{equation}
\label{eq:appD-delta-eta}
 \delta=\operatorname{dist}(z,\operatorname{spec}(H)),
 \qquad
 \eta_\delta=\frac1R\log\left(1+\frac{\delta}{2J}\right).
\end{equation}
Then, for all \(E,F\subset X\),
\begin{equation}
\label{eq:appD-CT-subset}
 \left\|\mathbf 1_E(H-z)^{-1}\mathbf 1_F\right\|
 \le
 \frac{2}{\delta}
 e^{-\eta_\delta d(E,F)}.
\end{equation}
In particular,
\begin{equation}
\label{eq:appD-CT-pointwise}
 \|(H-z)^{-1}(x,y)\|
 \le
 \frac{2}{\delta}e^{-\eta_\delta d(x,y)}.
\end{equation}
\end{theorem}

\begin{proof}
Put \(r=d(E,F)\) and define \(\varphi(x)=d(x,F)\).  Then \(\varphi=0\) on \(F\), \(\varphi\ge r\) on \(E\), and \(\varphi\) is one-Lipschitz.  Let
\begin{equation}
 H_\eta=W_{\eta,\varphi}HW_{\eta,\varphi}^{-1}.
\end{equation}
By \Cref{lem:appD-weighted-conjugation} and the choice \(\eta=\eta_\delta\),
\begin{equation}
\label{eq:appD-CT-perturbation-size}
 \|H_\eta-H\|
 \le
 J(e^{\eta R}-1)
 =\frac\delta2.
\end{equation}
Since \(\|(H-z)^{-1}\|=\delta^{-1}\), the operator
\begin{equation}
 \mathbf 1+(H-z)^{-1}(H_\eta-H)
\end{equation}
has inverse given by a norm-convergent Neumann series.  Hence \(H_\eta-z\) is invertible and
\begin{equation}
\label{eq:appD-CT-conjugated-resolvent}
 \|(H_\eta-z)^{-1}\|
 \le
 \frac{1}{\delta-\|H_\eta-H\|}
 \le
 \frac2\delta.
\end{equation}
The identity
\begin{equation}
\label{eq:appD-resolvent-conjugation}
 (H-z)^{-1}
 =W_{\eta,\varphi}^{-1}(H_\eta-z)^{-1}W_{\eta,\varphi}
\end{equation}
gives
\begin{align}
 \|\mathbf 1_E(H-z)^{-1}\mathbf 1_F\|
 &\le
 \|\mathbf 1_EW_{\eta,\varphi}^{-1}\|
 \|(H_\eta-z)^{-1}\|
 \|W_{\eta,\varphi}\mathbf 1_F\| \\
 &\le e^{-\eta r}\frac2\delta,
\end{align}
because \(\varphi\ge r\) on \(E\) and \(\varphi=0\) on \(F\).  This proves \eqref{eq:appD-CT-subset}.  Taking \(E=\{x\}\) and \(F=\{y\}\) yields \eqref{eq:appD-CT-pointwise}.
\end{proof}

The case \(J=0\) is degenerate: then \(H\) is block diagonal, and all off-diagonal blocks of every resolvent vanish.  The case \(R=0\) is identical.  Thus the assumptions \(R,J>0\) in \Cref{thm:appD-Combes-Thomas} exclude no nontrivial finite-range situation.

\begin{theorem}[Holomorphic multiplier locality]
\label{thm:appD-holomorphic-locality}
Let \(H=H^*\) satisfy the hypotheses of \Cref{thm:appD-Combes-Thomas}.  Let \(\Gamma\) be the union of finitely many positively oriented rectifiable Jordan curves in the resolvent set of \(H\).
Positive orientation means that each rectified curve has winding
number one in its own interior and zero in its exterior.
Assume their interiors cover \(\operatorname{spec}(H)\) and \(f\) is holomorphic on a neighborhood of the union of their closed interiors.  Write \(\operatorname{length}(\Gamma)\) for the sum of their lengths, counting multiplicities.  Put
\begin{equation}
\label{eq:appD-contour-constants}
 \delta_\Gamma
 =\inf_{z\in\Gamma}\operatorname{dist}(z,\operatorname{spec}(H)),
 \qquad
 \eta_\Gamma
 =\frac1R\log\left(1+\frac{\delta_\Gamma}{2J}\right).
\end{equation}
Then
\begin{equation}
\label{eq:appD-holomorphic-block-bound}
 \|\mathbf 1_E f(H)\mathbf 1_F\|
 \le
 \frac{\operatorname{length}(\Gamma)}{\pi\delta_\Gamma}
 \sup_{z\in\Gamma}|f(z)|
 e^{-\eta_\Gamma d(E,F)}.
\end{equation}
\end{theorem}

\begin{proof}
The sum of the contour integrals can count an eigenvalue more than once.  We construct an oriented integration measure $d\sigma$ of winding one on the spectrum.  Translate each curve by less than $\varepsilon>0$, small enough to preserve the enclosed eigenvalues and keep the closed interiors in the domain of holomorphy.  For almost every choice of translations, each pair of boundaries meets in arclength zero on both curves and $|z-\zeta|^{-1}$ is integrable against the product of their arclength measures.  Both facts follow by averaging over translations and using Fubini, since rectifiable curves have planar measure zero and $|z|^{-1}$ is locally integrable in the plane.

Merge the curves successively.  For two regions $A,B$ with oriented boundary measures $d\sigma_A,d\sigma_B$, retain $d\sigma_A$ outside $B$ and $d\sigma_B$ outside $A$.  The discarded parts have winding $\mathbf1_A(w)\mathbf1_B(w)$ at each $w$ off the boundaries.  Indeed, integrate
\begin{equation}
 \frac1{(z-w)(\zeta-w)}
 =\frac1{\zeta-z}\left(\frac1{z-w}-\frac1{\zeta-w}\right)
\end{equation}
against $d\sigma_A(z)d\sigma_B(\zeta)/(2\pi i)^2$ and use the two winding identities in the inner integrals.  The retained measure thus has winding $\mathbf1_{A\cup B}$.  Iteration gives $d\sigma$ supported within $\varepsilon$ of $\Gamma$ with total variation at most $\operatorname{length}(\Gamma)$.

For each eigenvalue $w$, the integral of $(f(z)-f(w))/(z-w)$ against $d\sigma(z)$ vanishes.  Indeed, as a function of $w$ it extends to an entire function by using the removable divided difference near the closed interiors and the integral of $f(z)/(z-w)$ outside them, where the winding vanishes.  It tends to zero at infinity.  The spectral theorem therefore gives
\begin{equation}
\label{eq:appD-Dunford-functional-calculus}
 f(H)=\frac{1}{2\pi i}\int f(z)(z-H)^{-1}\,d\sigma(z).
\end{equation}
Bound the integral by total variation and let $\varepsilon\downarrow0$.  Continuity near the compact set $\Gamma$ and \Cref{thm:appD-Combes-Thomas} give
\begin{align}
 \|\mathbf 1_E f(H)\mathbf 1_F\|
 &\le \frac{\operatorname{length}(\Gamma)}{2\pi}
 \sup_{z\in\Gamma}\bigl(|f(z)|\,\|\mathbf 1_E(z-H)^{-1}\mathbf 1_F\|\bigr) \\
 &\le
 \frac{\operatorname{length}(\Gamma)}{2\pi}
 \sup_{z\in\Gamma}|f(z)|
 \frac2{\delta_\Gamma}
 e^{-\eta_\Gamma d(E,F)},
\end{align}
which is \eqref{eq:appD-holomorphic-block-bound}.
\end{proof}

\begin{definition}[Uniform polynomial approximation error]
\label{def:appD-polynomial-error}
For a continuous function \(f\) on \(\operatorname{spec}(H)\), define
\begin{equation}
\label{eq:appD-best-polynomial-error}
 E_n(f;H)
 =\inf_{\deg p\le n}
 \sup_{\lambda\in\operatorname{spec}(H)}|f(\lambda)-p(\lambda)|.
\end{equation}
\end{definition}

\begin{theorem}[Locality from polynomial approximation]
\label{thm:appD-polynomial-locality}
If \(H=H^*\) has propagation at most \(R\), then for every continuous \(f\) on \(\operatorname{spec}(H)\), every integer \(n\ge0\), and all \(E,F\subset X\) satisfying \(d(E,F)>nR\),
\begin{equation}
\label{eq:appD-polynomial-locality}
 \|\mathbf 1_Ef(H)\mathbf 1_F\|
 \le E_n(f;H).
\end{equation}
\end{theorem}

\begin{proof}
Let \(p\) be any polynomial of degree at most \(n\).  By \Cref{lem:appD-product-propagation}, \(p(H)\) has propagation at most \(nR\), hence
\begin{equation}
 \mathbf 1_Ep(H)\mathbf 1_F=0.
\end{equation}
The continuous functional calculus gives
\begin{equation}
 \|f(H)-p(H)\|
 \le
 \sup_{\lambda\in\operatorname{spec}(H)}|f(\lambda)-p(\lambda)|.
\end{equation}
Therefore
\begin{equation}
 \|\mathbf 1_Ef(H)\mathbf 1_F\|
 =\|\mathbf 1_E(f(H)-p(H))\mathbf 1_F\|
 \le
 \sup_{\lambda\in\operatorname{spec}(H)}|f(\lambda)-p(\lambda)|.
\end{equation}
Taking the infimum over \(p\) proves \eqref{eq:appD-polynomial-locality}.
\end{proof}

\begin{corollary}[Analytic multipliers are exponentially local]
\label{cor:appD-analytic-polynomial-locality}
Assume that \(H=H^*\), that \(\operatorname{spec}(H)\subset[a,b]\), with \(a<b\), and that \(H\) has propagation at most \(R>0\).  Let
\begin{equation}
\label{eq:appD-affine-rescaling}
 F(\xi)=f\left(\frac{a+b}{2}+\frac{b-a}{2}\xi\right).
\end{equation}
Suppose that \(F\) is holomorphic in the interior of the Bernstein ellipse \(\mathcal E_\rho\), continuous on its closure, and satisfies \(\sup_{\mathcal E_\rho}|F|\le M_\rho\) for some \(\rho>1\).  Then
\begin{equation}
\label{eq:appD-analytic-locality}
 \|\mathbf 1_Ef(H)\mathbf 1_F\|
 \le
 \frac{2\rho M_\rho}{\rho-1}
 \exp\left[-\frac{\log\rho}{R}d(E,F)\right]
\end{equation}
whenever \(d(E,F)>R\).
\end{corollary}

\begin{proof}
The Chebyshev expansion of \(F\) has a degree-\(n\) truncation \(q_n\) satisfying
\begin{equation}
\label{eq:appD-Chebyshev-error}
 \sup_{[-1,1]}|F-q_n|
 \le
 \frac{2M_\rho}{\rho-1}\rho^{-n};
\end{equation}
see \cite{Trefethen2019}.  Pulling \(q_n\) back through the affine change of variables in \eqref{eq:appD-affine-rescaling} gives a polynomial \(p_n\) of degree at most \(n\) on \([a,b]\) with the same error.  Let
\begin{equation}
 n=\left\lceil\frac{d(E,F)}R\right\rceil-1.
\end{equation}
Then \(n\ge0\) and \(d(E,F)>nR\).  By \Cref{thm:appD-polynomial-locality} and \eqref{eq:appD-Chebyshev-error},
\begin{equation}
 \|\mathbf 1_Ef(H)\mathbf 1_F\|
 \le
 \frac{2M_\rho}{\rho-1}\rho^{-n}.
\end{equation}
Since \(n\ge d(E,F)/R-1\),
\begin{equation}
 \rho^{-n}
 \le
 \rho\exp\left[-\frac{\log\rho}{R}d(E,F)\right],
\end{equation}
which proves \eqref{eq:appD-analytic-locality}.
\end{proof}

Smooth compactly supported multipliers are not generally holomorphic and need not be exponentially local.  They nevertheless have rapidly decaying matrix elements.  The next theorem gives a finite-dimensional Helffer-Sj\"ostrand argument in a form sufficient for lattice applications.  The almost-analytic functional calculus is standard; the normalization used here follows \cite{HelfferSjostrand1989,DimassiSjostrand1999}.

\begin{theorem}[Rapid locality for smooth multipliers]
\label{thm:appD-smooth-locality}
Let \(H=H^*\) have propagation at most \(R>0\) and Schur bound \(J>0\).  Let \(N\ge1\) and \(f\in C_c^{N+2}(\mathbb R)\).  Then there exists a constant
\begin{equation}
 C_{N,f,H}=C\left(N,R,J,\operatorname{diam}(\operatorname{supp}f),
 \max_{0\le k\le N+2}\|f^{(k)}\|_\infty\right)
\end{equation}
such that
\begin{equation}
\label{eq:appD-smooth-locality}
 \|\mathbf 1_Ef(H)\mathbf 1_F\|
 \le
 C_{N,f,H}\bigl(1+d(E,F)\bigr)^{-N}
\end{equation}
for all \(E,F\subset X\).
\end{theorem}

\begin{proof}
Choose \(\chi\in C_c^\infty((-2,2))\) with \(\chi=1\) on \([-1,1]\), and define
\begin{equation}
\label{eq:appD-almost-analytic-extension}
 \widetilde f(z)
 =\chi(y)
 \sum_{k=0}^{N+1}
 \frac{(iy)^k}{k!}f^{(k)}(x),
 \qquad z=x+iy.
\end{equation}
A direct differentiation shows that there is a constant \(C_{N,f}\) such that
\begin{equation}
\label{eq:appD-dbar-bound}
 |\partial_{\bar z}\widetilde f(x+iy)|
 \le
 C_{N,f}|y|^{N+1}
\end{equation}
for \(|y|\le1\), while \(\partial_{\bar z}\widetilde f\) is bounded and supported in a compact set when \(1\le|y|\le2\).  The scalar Cauchy-Green formula applied to each spectral value of \(H\), followed by the finite-dimensional spectral theorem, gives
\begin{equation}
\label{eq:appD-Helffer-Sjostrand}
 f(H)
 =-\frac1\pi
 \int_{\mathbb C}
 \partial_{\bar z}\widetilde f(z)
 (z-H)^{-1}\,dx\,dy.
\end{equation}
The integral is absolutely convergent in operator norm because \(\|(z-H)^{-1}\|\le|y|^{-1}\) and \eqref{eq:appD-dbar-bound} vanishes to order at least two at \(y=0\).

Put \(r=d(E,F)\).  For \(0<|y|\le1\), \Cref{thm:appD-Combes-Thomas} gives
\begin{equation}
\label{eq:appD-small-y-CT}
 \|\mathbf 1_E(z-H)^{-1}\mathbf 1_F\|
 \le
 \frac2{|y|}
 \exp\left[-\frac{r}{R}
 \log\left(1+\frac{|y|}{2J}\right)\right].
\end{equation}
The elementary inequality \(\log(1+s)\ge s/(1+s)\) implies, for \(|y|\le1\),
\begin{equation}
\label{eq:appD-linear-eta}
 \frac1R\log\left(1+\frac{|y|}{2J}\right)
 \ge
 c_{R,J}|y|,
 \qquad
 c_{R,J}=\frac1{R(2J+1)}.
\end{equation}
Using \eqref{eq:appD-dbar-bound}, \eqref{eq:appD-small-y-CT}, and \eqref{eq:appD-linear-eta}, the contribution of \(|y|\le1\) to the block norm in \eqref{eq:appD-Helffer-Sjostrand} is bounded by a constant times
\begin{equation}
\label{eq:appD-gamma-integral}
 \int_0^1 y^N e^{-c_{R,J}ry}\,dy
 \le
 \frac{N!}{(c_{R,J}r)^{N+1}}
\end{equation}
when \(r>0\).  The contribution of \(1\le|y|\le2\) is exponentially small in \(r\), because the Combes-Thomas exponent is then bounded below by a positive constant independent of \(y\).  If \(r\le1\), the operator norm estimate \(\|f(H)\|\le\|f\|_\infty\) supplies a uniform bound.  Combining the two regimes and weakening the power \(N+1\) to \(N\) gives \eqref{eq:appD-smooth-locality}.
\end{proof} 
\Dtopic{technical.57}{Positive Laplace multipliers and heat propagation}
\begin{definition}[Completely monotone function]
\label{def:appD-completely-monotone}
A function \(f:(0,\infty)\to\mathbb R\) is completely monotone if \(f\in C^\infty(0,\infty)\) and
\begin{equation}
\label{eq:appD-CM-definition}
 (-1)^nf^{(n)}(\lambda)\ge0
\end{equation}
for every \(n\in\mathbb N_0\) and \(\lambda>0\).
\end{definition}

Bernstein's theorem states that \(f\) is completely monotone if and only if there exists a unique positive Borel measure \(\rho\) on \([0,\infty)\) such that
\begin{equation}
\label{eq:appD-Bernstein-representation}
 f(\lambda)
 =\int_{[0,\infty)}e^{-t\lambda}\,d\rho(t),
 \qquad \lambda>0.
\end{equation}
Moreover, \(f(0+)<\infty\) if and only if \(\rho\) is finite, and then \(\rho([0,\infty))=f(0+)\); see \cite[Theorem~1.4]{SchillingSongVondracek2012}.

\begin{proposition}[Laplace functional calculus]
\label{prop:appD-Laplace-functional-calculus}
Let \(L\ge0\) be self-adjoint on a Hilbert space \(\mathscr H\), and let \(\rho\) be a finite positive Borel measure on \([0,\infty)\).  Define \(f\) by \eqref{eq:appD-Bernstein-representation}.  Then
\begin{equation}
\label{eq:appD-operator-Bernstein}
 f(L)
 =\int_{[0,\infty)}e^{-tL}\,d\rho(t),
\end{equation}
where the integral converges in operator norm.  The operator \(f(L)\) is bounded, self-adjoint, and nonnegative, with
\begin{equation}
\label{eq:appD-Laplace-norm}
 0\le f(L)\le f(0+)\mathbf 1,
 \qquad
 \|f(L)\|\le f(0+).
\end{equation}
If each \(e^{-tL}\) preserves a closed convex cone \(\mathscr C\subset\mathscr H\), then \(f(L)\mathscr C\subset\mathscr C\).
\end{proposition}

\begin{proof}
Let \(E_L\) be the spectral measure of \(L\).  For \(u\in\mathscr H\), the map \(t\mapsto e^{-tL}u\) is strongly continuous and satisfies \(\|e^{-tL}u\|\le\|u\|\).  Hence the Bochner integral on the right-hand side of \eqref{eq:appD-operator-Bernstein} exists.  For \(u,v\in\mathscr H\), Fubini's theorem and the spectral theorem give
\begin{align}
 \left\langle u,
 \int e^{-tL}\,d\rho(t)v\right\rangle
 &=\int_{[0,\infty)}
 \int_{[0,\infty)}e^{-t\lambda}\,
 d\langle u,E_L(\lambda)v\rangle\,d\rho(t) \\
 &=\int_{[0,\infty)}f(\lambda)
 \,d\langle u,E_L(\lambda)v\rangle
 =\langle u,f(L)v\rangle.
\end{align}
This proves \eqref{eq:appD-operator-Bernstein}.  Since \(e^{-tL}\ge0\) in the Hilbert-space operator order, the integral is nonnegative.  The scalar bound \(0\le f(\lambda)\le f(0+)\) on \([0,\infty)\) gives \eqref{eq:appD-Laplace-norm}.  If \(\mathscr C\) is invariant under every semigroup operator, then finite positive linear combinations of the vectors \(e^{-tL}u\), \(u\in\mathscr C\), belong to \(\mathscr C\).  Closedness of \(\mathscr C\) and approximation of the Bochner integral by positive simple functions imply invariance under \(f(L)\).
\end{proof}

\begin{lemma}[No nonzero compactly supported completely monotone multiplier]
\label{lem:appD-no-compact-CM}
\label{lem:no-compact-cm}
Let \(f\) be completely monotone and not identically zero.  Then
\begin{equation}
\label{eq:appD-CM-strictly-positive}
 f(\lambda)>0
\end{equation}
for every \(\lambda>0\).  Consequently, a nonzero completely monotone function cannot have compact support in \([0,\infty)\).
\end{lemma}

\begin{proof}
By Bernstein's theorem, \(f\) has the representation \eqref{eq:appD-Bernstein-representation} with a nonzero positive measure \(\rho\).  For every finite \(t\) and every \(\lambda>0\), the integrand \(e^{-t\lambda}\) is strictly positive.  The integral of a strictly positive measurable function against a nonzero positive measure is strictly positive, which proves \eqref{eq:appD-CM-strictly-positive}.  A compactly supported function vanishes for all sufficiently large \(\lambda\), contradicting \eqref{eq:appD-CM-strictly-positive}.
\end{proof}

Operator positivity and positivity preservation are logically independent.  The following finite-dimensional examples prevent their accidental identification.

\begin{proposition}[Independence of two positivity notions]
\label{prop:appD-two-positivities}
On \(\mathbb C^2\) with the standard coordinate cone \(\mathbb R_+^2\), the matrix
\begin{equation}
\label{eq:appD-positive-not-preserving}
 A=\begin{pmatrix}1&-1\\-1&1\end{pmatrix}
\end{equation}
is nonnegative in the Hilbert-space operator order but does not preserve \(\mathbb R_+^2\).  The matrix
\begin{equation}
\label{eq:appD-preserving-not-positive}
 B=\begin{pmatrix}0&1\\1&0\end{pmatrix}
\end{equation}
preserves \(\mathbb R_+^2\) but is not nonnegative in the Hilbert-space operator order.
\end{proposition}

\begin{proof}
For \(z=(z_1,z_2)\in\mathbb C^2\),
\begin{equation}
 \langle z,Az\rangle=|z_1-z_2|^2\ge0,
\end{equation}
so \(A\ge0\).  However, \(A(0,1)=(-1,1)\notin\mathbb R_+^2\).  The matrix \(B\) interchanges the two coordinates and therefore preserves \(\mathbb R_+^2\).  Its eigenvalues are \(1\) and \(-1\), so it is not nonnegative.
\end{proof}

\begin{proposition}[Resolvent powers as positive Laplace mixtures]
\label{prop:appD-resolvent-powers}
Let \(L\ge0\) be self-adjoint, let \(m>0\), and let \(s>0\).  Then
\begin{equation}
\label{eq:appD-fractional-resolvent}
 (L+m^2)^{-s}
 =\frac1{\Gamma(s)}
 \int_0^\infty
 t^{s-1}e^{-m^2t}e^{-tL}\,dt,
\end{equation}
where the integral converges in operator norm.  In particular, \((L+m^2)^{-s}\) is a bounded nonnegative operator.
\end{proposition}

\begin{proof}
For \(\lambda\ge0\), the substitution \(u=t(\lambda+m^2)\) in the Euler gamma integral gives
\begin{equation}
\label{eq:appD-scalar-gamma}
 \frac1{\Gamma(s)}
 \int_0^\infty t^{s-1}e^{-t(\lambda+m^2)}\,dt
 =(\lambda+m^2)^{-s}.
\end{equation}
The integrand in \eqref{eq:appD-fractional-resolvent} has norm at most \(t^{s-1}e^{-m^2t}/\Gamma(s)\), whose integral equals \(m^{-2s}\).  Hence the operator integral converges in norm.  Applying the spectral theorem and \eqref{eq:appD-scalar-gamma} proves \eqref{eq:appD-fractional-resolvent}.  Positivity follows from \Cref{prop:appD-Laplace-functional-calculus}.
\end{proof}

\begin{lemma}[Duhamel formula]
\label{lem:appD-Duhamel}
Let \(L_0,L_1\ge0\) be bounded self-adjoint operators.  Then, for \(t\ge0\),
\begin{equation}
\label{eq:appD-Duhamel}
 e^{-tL_1}-e^{-tL_0}
 =-\int_0^t
 e^{-(t-r)L_1}(L_1-L_0)e^{-rL_0}\,dr.
\end{equation}
Consequently,
\begin{equation}
\label{eq:appD-heat-Lipschitz}
 \|e^{-tL_1}-e^{-tL_0}\|
 \le t\|L_1-L_0\|.
\end{equation}
\end{lemma}

\begin{proof}
Define
\begin{equation}
 F(r)=e^{-(t-r)L_1}e^{-rL_0},
 \qquad 0\le r\le t.
\end{equation}
Because the operators are bounded, \(F\) is differentiable in operator norm and
\begin{equation}
 F'(r)
 =e^{-(t-r)L_1}(L_1-L_0)e^{-rL_0}.
\end{equation}
Since \(F(t)=e^{-tL_0}\) and \(F(0)=e^{-tL_1}\), integration gives \eqref{eq:appD-Duhamel}.  The semigroups are contractions, so taking norms yields \eqref{eq:appD-heat-Lipschitz}.
\end{proof}

\begin{corollary}[Lipschitz dependence of Laplace multipliers]
\label{cor:appD-Laplace-Lipschitz}
Under the hypotheses of \Cref{lem:appD-Duhamel}, let \(\rho\) be a positive Borel measure satisfying
\begin{equation}
\label{eq:appD-first-moment}
 M_1(\rho)=\int_0^\infty t\,d\rho(t)<\infty.
\end{equation}
Then the integral of the difference converges in operator norm and
\begin{equation}
 \left\|\int_{[0,\infty)}(e^{-tL_1}-e^{-tL_0})\,d\rho(t)\right\|
 \le M_1(\rho)\|L_1-L_0\|.
\end{equation}
If, in addition, \(\int_{[0,\infty)}e^{-t\lambda_*}\,d\rho(t)<\infty\) for some \(\lambda_*>0\), then \(\rho\) is finite and \(f(\lambda)\equiv\int_{[0,\infty)}e^{-t\lambda}\,d\rho(t)\) satisfies
\begin{equation}
\label{eq:appD-Laplace-Lipschitz}
 \|f(L_1)-f(L_0)\|
 \le M_1(\rho)\|L_1-L_0\|.
\end{equation}
\end{corollary}

\begin{proof}
The norm bound \eqref{eq:appD-heat-Lipschitz} gives an integrable majorant for the difference.  For the second assertion, integrate \(1\le e^{-t\lambda_*}+t\lambda_*\) to obtain \(\rho([0,\infty))<\infty\).  By \Cref{prop:appD-Laplace-functional-calculus} each integral now converges in operator norm, so their difference equals the integral above.
\end{proof} 
The Combes-Thomas argument also gives a finite-propagation heat-semigroup bound.  This estimate has the large-deviation form appropriate to bounded jump generators.  A Gaussian Davies-Gaffney estimate requires additional metric and form hypotheses and is therefore treated separately.

\begin{theorem}[Finite-propagation semigroup estimate]
\label{thm:appD-finite-propagation-semigroup}
Let \(H\ge0\) be self-adjoint with propagation at most \(R>0\) and Schur bound \(J>0\).  Define
\begin{equation}
\label{eq:appD-Phi-function}
 \Phi(s)=
 \begin{cases}
 0,&0\le s\le1,\\
 s\log s-s+1,&s>1.
 \end{cases}
\end{equation}
Then, for \(t>0\) and \(E,F\subset X\),
\begin{equation}
\label{eq:appD-semigroup-Poisson}
 \|\mathbf 1_Ee^{-tH}\mathbf 1_F\|
 \le
 \exp\left[
 -tJ\Phi\left(\frac{d(E,F)}{tJR}\right)
 \right].
\end{equation}
\end{theorem}

\begin{proof}
Put \(r=d(E,F)\), let \(\varphi(x)=d(x,F)\), and define \(H_\eta=W_{\eta,\varphi}HW_{\eta,\varphi}^{-1}\).  By \Cref{lem:appD-weighted-conjugation},
\begin{equation}
 \|H_\eta-H\|
 \le J(e^{\eta R}-1)
 \qquad(\eta\ge0).
\end{equation}
Since \(H\ge0\), \(\|e^{-tH}\|\le1\).  The variation-of-constants formula for \(H_\eta=H+(H_\eta-H)\), followed by Gronwall's inequality, gives
\begin{equation}
\label{eq:appD-conjugated-semigroup-norm}
 \|e^{-tH_\eta}\|
 \le
 \exp\left[tJ(e^{\eta R}-1)\right].
\end{equation}
The exact conjugation identity
\begin{equation}
 e^{-tH}
 =W_{\eta,\varphi}^{-1}e^{-tH_\eta}W_{\eta,\varphi}
\end{equation}
implies
\begin{equation}
\label{eq:appD-preoptimized-semigroup}
 \|\mathbf 1_Ee^{-tH}\mathbf 1_F\|
 \le
 \exp\left[-\eta r+tJ(e^{\eta R}-1)\right]
\end{equation}
for every \(\eta\ge0\).  If \(r\le tJR\), choosing \(\eta=0\) gives \(1\), which equals the right-hand side of \eqref{eq:appD-semigroup-Poisson}.  If \(r>tJR\), the exponent in \eqref{eq:appD-preoptimized-semigroup} is minimized at
\begin{equation}
 e^{\eta R}=\frac{r}{tJR}.
\end{equation}
Substitution gives
\begin{equation}
 -\frac rR\log\left(\frac{r}{tJR}\right)
 +\frac rR-tJ
 =-tJ\Phi\left(\frac{r}{tJR}\right),
\end{equation}
which proves \eqref{eq:appD-semigroup-Poisson}.
\end{proof}

\begin{definition}[Gaussian Davies-Gaffney estimate]
\label{def:appD-DG}
A nonnegative self-adjoint operator \(L\) on a metric measure Hilbert space satisfies a Gaussian Davies-Gaffney estimate with constants \(C_0\ge1\) and \(c_0>0\) if
\begin{equation}
\label{eq:appD-DG}
 \|\mathbf 1_Ee^{-tL}\mathbf 1_F\|
 \le
 C_0\exp\left[-c_0\frac{d(E,F)^2}{t}\right]
\end{equation}
for all measurable \(E,F\) and all \(t>0\).
\end{definition}

\begin{theorem}[Exponential locality of Laplace mixtures]
\label{thm:appD-Laplace-mixture-locality}
Assume that \(L\) satisfies \eqref{eq:appD-DG}.  Let \(\rho\) be a positive Borel measure on \([0,\infty)\) for which
\begin{equation}
\label{eq:appD-positive-exponential-moment}
 M_\alpha(\rho)
 =\int_{[0,\infty)}e^{\alpha t}\,d\rho(t)<\infty
\end{equation}
for some \(\alpha>0\), and define
\begin{equation}
 f(\lambda)=\int_{[0,\infty)}e^{-t\lambda}\,d\rho(t).
\end{equation}
Then
\begin{equation}
\label{eq:appD-Laplace-exponential-locality}
 \|\mathbf 1_Ef(L)\mathbf 1_F\|
 \le
 C_0M_\alpha(\rho)
 \exp\left[-2\sqrt{\alpha c_0}\,d(E,F)\right].
\end{equation}
\end{theorem}

\begin{proof}
Put \(r=d(E,F)\).  Decompose \(\rho=\rho(\{0\})\delta_0+\rho_+\), where \(\rho_+\) is supported in \((0,\infty)\).  If \(r>0\), then \(\mathbf 1_Ee^{-0L}\mathbf 1_F=\mathbf 1_E\mathbf 1_F=0\), so the atom at zero contributes nothing.  If \(r=0\), the estimate follows directly from \(\|f(L)\|\le\rho([0,\infty))\le M_\alpha(\rho)\) and \(C_0\ge1\).  We may therefore assume \(r>0\) and integrate only over \(t>0\).  By \Cref{prop:appD-Laplace-functional-calculus} and \eqref{eq:appD-DG},
\begin{equation}
 \|\mathbf 1_Ef(L)\mathbf 1_F\|
 \le
 C_0\int_{(0,\infty)}
 \exp\left[-c_0\frac{r^2}{t}\right]d\rho(t).
\end{equation}
For every \(t>0\), the arithmetic-geometric mean inequality gives
\begin{equation}
\label{eq:appD-AMGM}
 c_0\frac{r^2}{t}+\alpha t
 \ge2r\sqrt{\alpha c_0}.
\end{equation}
Hence
\begin{equation}
 \exp\left[-c_0\frac{r^2}{t}\right]
 \le
 e^{-2r\sqrt{\alpha c_0}}e^{\alpha t}.
\end{equation}
Integration proves \eqref{eq:appD-Laplace-exponential-locality}.
\end{proof}

\begin{corollary}[Massive fractional resolvent locality]
\label{cor:appD-massive-resolvent-locality}
Assume \eqref{eq:appD-DG}.  Let \(m>0\), \(s>0\), and \(0<\alpha<m^2\).  Then
\begin{equation}
\label{eq:appD-fractional-resolvent-locality}
 \|\mathbf 1_E(L+m^2)^{-s}\mathbf 1_F\|
 \le
 C_0(m^2-\alpha)^{-s}
 \exp\left[-2\sqrt{\alpha c_0}\,d(E,F)\right].
\end{equation}
\end{corollary}

\begin{proof}
In \eqref{eq:appD-fractional-resolvent}, the representing measure is
\begin{equation}
 d\rho(t)=\Gamma(s)^{-1}t^{s-1}e^{-m^2t}\,dt.
\end{equation}
Its positive exponential moment is
\begin{equation}
 M_\alpha(\rho)
 =\frac1{\Gamma(s)}
 \int_0^\infty t^{s-1}e^{-(m^2-\alpha)t}\,dt
 =(m^2-\alpha)^{-s}.
\end{equation}
Apply \Cref{thm:appD-Laplace-mixture-locality}.
\end{proof} 
Let \(L\ge0\) be self-adjoint on a Hilbert space, let \(m>0\), let \(s>0\), and fix a scale factor \(b>1\).  For \(j\in\mathbb Z\), define the disjoint heat-time intervals
\begin{equation}
\label{eq:appD-heat-intervals}
 I_j=[b^{2j},b^{2(j+1)}).
\end{equation}
Their union is \((0,\infty)\).

\Dtopic{technical.58}{Covariance shells and positive approximations}
\begin{definition}[Positive heat-time shell]
\label{def:appD-positive-shell}
The \(j\)-th heat-time shell of the massive fractional covariance is
\begin{equation}
\label{eq:appD-positive-shell}
 C_j^{(m,s)}
 =\frac1{\Gamma(s)}
 \int_{I_j}
 t^{s-1}e^{-m^2t}e^{-tL}\,dt.
\end{equation}
\end{definition}

\begin{theorem}[Exact positive shell decomposition]
\label{thm:appD-exact-shell-decomposition}
Each \(C_j^{(m,s)}\) is bounded, self-adjoint, and nonnegative.  Moreover,
\begin{equation}
\label{eq:appD-shell-sum}
 (L+m^2)^{-s}
 =\sum_{j\in\mathbb Z}C_j^{(m,s)},
\end{equation}
where the series converges in operator norm.  If
\begin{equation}
\label{eq:appD-shell-mass}
 \mu_j^{(m,s)}
 =\frac1{\Gamma(s)}
 \int_{I_j}t^{s-1}e^{-m^2t}\,dt,
\end{equation}
then
\begin{equation}
\label{eq:appD-shell-norm-bound}
 0\le C_j^{(m,s)}\le\mu_j^{(m,s)}\mathbf 1,
 \qquad
 \|C_j^{(m,s)}\|\le\mu_j^{(m,s)},
\end{equation}
and
\begin{equation}
\label{eq:appD-shell-mass-bound}
 \mu_j^{(m,s)}
 \le
 \frac{b^{2s(j+1)}-b^{2sj}}{s\Gamma(s)}
 e^{-m^2b^{2j}}.
\end{equation}
\end{theorem}

\begin{proof}
Positivity and self-adjointness follow from \Cref{prop:appD-Laplace-functional-calculus} applied to the finite positive measure supported on \(I_j\).  The bound \eqref{eq:appD-shell-norm-bound} follows from \(\|e^{-tL}\|\le1\).  Since \(e^{-m^2t}\le e^{-m^2b^{2j}}\) on \(I_j\), direct integration gives \eqref{eq:appD-shell-mass-bound}.

Let
\begin{equation}
 S_{M,N}=\sum_{j=-M}^{N}C_j^{(m,s)}.
\end{equation}
By \eqref{eq:appD-positive-shell},
\begin{equation}
 S_{M,N}
 =\frac1{\Gamma(s)}
 \int_{b^{-2M}}^{b^{2(N+1)}}
 t^{s-1}e^{-m^2t}e^{-tL}\,dt.
\end{equation}
The omitted small-time tail has norm at most
\begin{equation}
 \frac1{\Gamma(s)}\int_0^{b^{-2M}}t^{s-1}\,dt
 =\frac{b^{-2Ms}}{s\Gamma(s)},
\end{equation}
and the omitted large-time tail has norm at most
\begin{equation}
 \frac1{\Gamma(s)}
 \int_{b^{2(N+1)}}^\infty t^{s-1}e^{-m^2t}\,dt,
\end{equation}
which tends to zero as \(N\to\infty\).  Therefore the shell series converges in operator norm to the full integral in \eqref{eq:appD-fractional-resolvent}, proving \eqref{eq:appD-shell-sum}.
\end{proof}

\begin{corollary}[Scale localization under a Davies-Gaffney estimate]
\label{cor:appD-shell-localization}
If \(L\) satisfies \eqref{eq:appD-DG}, then
\begin{equation}
\label{eq:appD-shell-localization}
 \|\mathbf 1_EC_j^{(m,s)}\mathbf 1_F\|
 \le
 C_0\mu_j^{(m,s)}
 \exp\left[-c_0\frac{d(E,F)^2}{b^{2(j+1)}}\right].
\end{equation}
\end{corollary}

\begin{proof}
For \(t\in I_j\), \(t<b^{2(j+1)}\), so
\begin{equation}
 \exp\left[-c_0\frac{d(E,F)^2}{t}\right]
 \le
 \exp\left[-c_0\frac{d(E,F)^2}{b^{2(j+1)}}\right].
\end{equation}
Insert this estimate into \eqref{eq:appD-positive-shell}, use \eqref{eq:appD-DG}, and integrate the scalar weight.
\end{proof}

The massless finite-volume covariance requires removal of the zero eigenspace.  The following statement is exact and uses only the positive spectral gap above the finite-dimensional kernel.

\begin{theorem}[Positive shells for the massless pseudoinverse]
\label{thm:appD-massless-pseudoinverse}
Let \(L\ge0\) be self-adjoint on a finite-dimensional Hilbert space, let \(P_0=\mathbf 1_{\{0\}}(L)\), and suppose that
\begin{equation}
\label{eq:appD-positive-eigenvalue}
 \lambda_1
 =\min\bigl(\operatorname{spec}(L)\setminus\{0\}\bigr)>0.
\end{equation}
For \(s>0\), define the reduced inverse power
\begin{equation}
 L_{\perp}^{-s}
 =\int_{(0,\infty)}\lambda^{-s}\,dE_L(\lambda).
\end{equation}
Then
\begin{equation}
\label{eq:appD-massless-Laplace}
 L_{\perp}^{-s}
 =\frac1{\Gamma(s)}
 \int_0^\infty t^{s-1}e^{-tL}(\mathbf 1-P_0)\,dt,
\end{equation}
and the integral converges in operator norm.  Partitioning the integral over the intervals \(I_j\) yields a norm-convergent sum of nonnegative shells.
\end{theorem}

\begin{proof}
On \(\operatorname{Ran}(\mathbf 1-P_0)\), the spectrum of \(L\) lies in \([\lambda_1,\infty)\).  Hence
\begin{equation}
 \|e^{-tL}(\mathbf 1-P_0)\|
 \le e^{-\lambda_1t}.
\end{equation}
The scalar weight \(t^{s-1}e^{-\lambda_1t}\) is integrable on \((0,\infty)\), so the integral in \eqref{eq:appD-massless-Laplace} converges in norm.  Applying the scalar gamma identity \eqref{eq:appD-scalar-gamma} to each positive eigenvalue proves the formula.  Each interval integral is nonnegative because \(e^{-tL}(\mathbf 1-P_0)\ge0\), and the proof of norm convergence is identical to the argument in \Cref{thm:appD-exact-shell-decomposition}, with \(e^{-\lambda_1t}\) controlling the large-time tail.
\end{proof}

The heat shells have rapidly decaying tails but are not of exact finite propagation.  On a finite spectral interval they admit positive finite-propagation approximants from below with positive remainders.

\begin{theorem}[Positive finite-propagation approximation from below]
\label{thm:appD-positive-finite-propagation-approximation}
Let \(H=H^*\) have propagation at most \(R\) and spectrum contained in a compact interval \(K\subset\mathbb R\).  Let \(g\in C(K)\) satisfy
\begin{equation}
\label{eq:appD-strict-positive-symbol}
 0<g_{\min}
 =\min_{\lambda\in K}g(\lambda)
 \le g(\lambda)
 \le g_{\max}.
\end{equation}
Put \(h=\sqrt g\), \(h_{\min}=\sqrt{g_{\min}}\), and \(h_{\max}=\sqrt{g_{\max}}\).  For every \(\varepsilon\in(0,h_{\min})\), choose a real polynomial \(p\) satisfying
\begin{equation}
\label{eq:appD-sqrt-approximation}
 \sup_{\lambda\in K}|p(\lambda)-h(\lambda)|\le\varepsilon,
\end{equation}
and define
\begin{equation}
\label{eq:appD-scaled-polynomial}
 q(\lambda)
 =\frac{p(\lambda)}{1+\varepsilon/h_{\min}}.
\end{equation}
Then
\begin{equation}
\label{eq:appD-positive-approximation-order}
 0\le q(H)^2\le g(H),
\end{equation}
\(q(H)^2\) has propagation at most \(2R\deg p\), and
\begin{equation}
\label{eq:appD-positive-remainder-bound}
 \|g(H)-q(H)^2\|
 \le
 2h_{\max}\varepsilon
 \left(1+\frac{h_{\max}}{h_{\min}}\right).
\end{equation}
\end{theorem}

\begin{proof}
The existence of \(p\) follows from the Weierstrass approximation theorem.  For every \(\lambda\in K\),
\begin{equation}
 |p(\lambda)|
 \le h(\lambda)+\varepsilon
 \le h(\lambda)\left(1+\frac{\varepsilon}{h_{\min}}\right).
\end{equation}
Therefore \(|q(\lambda)|\le h(\lambda)\), and hence
\begin{equation}
 0\le q(\lambda)^2\le h(\lambda)^2=g(\lambda).
\end{equation}
The continuous functional calculus proves \eqref{eq:appD-positive-approximation-order}.  By \Cref{lem:appD-product-propagation}, \(q(H)\) has propagation at most \(R\deg p\), and its square has propagation at most \(2R\deg p\).

Set \(\eta=\varepsilon/h_{\min}\).  From \eqref{eq:appD-scaled-polynomial},
\begin{align}
 |h-q|
 &\le
 \frac{|h-p|}{1+\eta}
 +\frac{\eta h}{1+\eta} \\
 &\le
 \varepsilon+\frac{\varepsilon}{h_{\min}}h_{\max}.
\end{align}
Since \(|q|\le h\),
\begin{align}
 0\le g-q^2
 &=(h-|q|)(h+|q|) \\
 &\le2h_{\max}|h-|q|| \\
 &\le2h_{\max}|h-q| \\
 &\le
 2h_{\max}\varepsilon
 \left(1+\frac{h_{\max}}{h_{\min}}\right).
\end{align}
Taking the supremum over \(K\) and applying the continuous functional calculus gives \eqref{eq:appD-positive-remainder-bound}.
\end{proof}

\begin{corollary}[Finite-propagation pieces plus positive tails]
\label{cor:appD-finite-propagation-plus-tails}
Assume that \(H\) is finite dimensional and let \(C_j^{(m,s)}=g_j(H)\) be the shell in \eqref{eq:appD-positive-shell}.  For every positive summable sequence \((\delta_j)_{j\in\mathbb Z}\), there exist nonnegative operators \(Q_j,R_j\) such that
\begin{equation}
\label{eq:appD-Q-R-decomposition}
 C_j^{(m,s)}=Q_j+R_j,
 \qquad
 Q_j\text{ has finite propagation},
 \qquad
 \|R_j\|\le\delta_j,
\end{equation}
and
\begin{equation}
\label{eq:appD-full-Q-R-decomposition}
 (H+m^2)^{-s}
 =\sum_{j\in\mathbb Z}Q_j
 +\sum_{j\in\mathbb Z}R_j
\end{equation}
with convergence in operator norm.
\end{corollary}

\begin{proof}
For fixed \(j\), the scalar shell symbol
\begin{equation}
 g_j(\lambda)
 =\frac1{\Gamma(s)}
 \int_{I_j}t^{s-1}e^{-m^2t}e^{-t\lambda}\,dt
\end{equation}
is continuous and strictly positive on the compact spectrum of \(H\).  Apply \Cref{thm:appD-positive-finite-propagation-approximation} with \(\varepsilon\) small enough that the bound in \eqref{eq:appD-positive-remainder-bound} is at most \(\delta_j\).  Define \(Q_j=q_j(H)^2\) and \(R_j=C_j^{(m,s)}-Q_j\).  Then \(Q_j,R_j\ge0\), \(Q_j\) has finite propagation, and \(\|R_j\|\le\delta_j\).  The shell series converges in norm by \Cref{thm:appD-exact-shell-decomposition}, and the tail series converges absolutely in norm because \(\sum_j\delta_j<\infty\).  Therefore the series of \(Q_j=C_j^{(m,s)}-R_j\) also converges in norm, proving \eqref{eq:appD-full-Q-R-decomposition}.
\end{proof}

The construction in \Cref{cor:appD-finite-propagation-plus-tails} is unconditional at fixed finite volume, but it does not provide scale-optimal propagation radii or background-uniform polynomial degrees.  Exact positive finite-range decompositions with uniform scale bounds are stronger results.  Such decompositions are known for specified scalar lattice and Dirichlet-form covariances under additional structural assumptions \cite{BGM2004,Bauerschmidt2013}; extending them to a full non-Abelian gauge-covariant fluctuation family requires a separate theorem.

\begin{corollary}[Background stability of heat shells]
\label{cor:appD-shell-background-stability}
Let \(L_0,L_1\ge0\) be bounded self-adjoint operators.  Then
\begin{equation}
\label{eq:appD-shell-background-stability}
 \|C_{j,L_1}^{(m,s)}-C_{j,L_0}^{(m,s)}\|
 \le
 \nu_j^{(m,s)}\|L_1-L_0\|,
\end{equation}
where
\begin{equation}
\label{eq:appD-shell-first-moment}
 \nu_j^{(m,s)}
 =\frac1{\Gamma(s)}
 \int_{I_j}t^s e^{-m^2t}\,dt.
\end{equation}
\end{corollary}

\begin{proof}
Apply \Cref{lem:appD-Duhamel} inside the shell integral and use \eqref{eq:appD-heat-Lipschitz}.
\end{proof} 
\Dtopic{technical.59}{Heat traces and spectral determinants}
\begin{definition}[Reduced spectral zeta function]
\label{def:appD-finite-zeta}
Let \(L\ge0\) act on an \(N\)-dimensional Hilbert space.  Let \(P_0=\mathbf 1_{\{0\}}(L)\), and let \(\lambda_1,\dots,\lambda_r\) be the positive eigenvalues of \(L\), repeated with multiplicity.  The reduced spectral zeta function is
\begin{equation}
\label{eq:appD-finite-zeta}
 \zeta_L(s)
 =\operatorname{Tr}\bigl((\mathbf 1-P_0)L^{-s}\bigr)
 =\sum_{k=1}^r\lambda_k^{-s},
 \qquad s\in\mathbb C.
\end{equation}
The reduced zeta determinant is
\begin{equation}
\label{eq:appD-zeta-determinant-definition}
 \det{}'_{\zeta}L
 =\exp[-\zeta_L'(0)].
\end{equation}
\end{definition}

\begin{proposition}[Finite-dimensional zeta identities]
\label{prop:appD-finite-zeta-identities}
The function \(\zeta_L\) in \eqref{eq:appD-finite-zeta} is entire and
\begin{equation}
\label{eq:appD-finite-zeta-product}
 \det{}'_{\zeta}L
 =\prod_{k=1}^r\lambda_k.
\end{equation}
If \(c>0\), then
\begin{equation}
\label{eq:appD-zeta-scaling}
 \zeta_{cL}(s)=c^{-s}\zeta_L(s),
 \qquad
 \det{}'_{\zeta}(cL)=c^r\det{}'_{\zeta}L.
\end{equation}
If \(U\) is unitary, then
\begin{equation}
\label{eq:appD-zeta-unitary-invariance}
 \zeta_{ULU^*}(s)=\zeta_L(s),
 \qquad
 \det{}'_{\zeta}(ULU^*)=\det{}'_{\zeta}L.
\end{equation}
\end{proposition}

\begin{proof}
Each scalar function \(s\mapsto\lambda_k^{-s}=e^{-s\log\lambda_k}\) is entire, so the finite sum \(\zeta_L\) is entire.  Differentiating at zero gives
\begin{equation}
 \zeta_L'(0)
 =-\sum_{k=1}^r\log\lambda_k,
\end{equation}
which proves \eqref{eq:appD-finite-zeta-product}.  The positive eigenvalues of \(cL\) are \(c\lambda_k\), so
\begin{equation}
 \zeta_{cL}(s)
 =\sum_k(c\lambda_k)^{-s}
 =c^{-s}\zeta_L(s).
\end{equation}
Differentiating at zero proves the determinant scaling formula.  Unitary conjugation preserves the spectrum with multiplicity, which proves \eqref{eq:appD-zeta-unitary-invariance}.
\end{proof}

\begin{proposition}[Heat-trace representation]
\label{prop:appD-finite-heat-zeta}
For \(\operatorname{Re}s>0\),
\begin{equation}
\label{eq:appD-finite-heat-zeta}
 \zeta_L(s)
 =\frac1{\Gamma(s)}
 \int_0^\infty
 t^{s-1}
 \left(\operatorname{Tr}(e^{-tL})-\dim\ker L\right)dt.
\end{equation}
\end{proposition}
\begin{proof}
Since
\begin{equation}
 \operatorname{Tr}(e^{-tL})-\dim\ker L
 =\sum_{k=1}^re^{-t\lambda_k},
\end{equation}
the integrand in \eqref{eq:appD-finite-heat-zeta} is a finite sum.  For \(\operatorname{Re}s>0\), the scalar gamma identity gives
\begin{equation}
 \frac1{\Gamma(s)}
 \int_0^\infty t^{s-1}e^{-t\lambda_k}\,dt
 =\lambda_k^{-s}.
\end{equation}
Termwise integration proves \eqref{eq:appD-finite-heat-zeta}.
\end{proof}

\begin{theorem}[Variation of the reduced determinant]
\label{thm:appD-zeta-variation}
Let \(\tau\mapsto L(\tau)\) be a \(C^1\) family of nonnegative self-adjoint matrices on a fixed finite-dimensional Hilbert space.  Assume that the kernel projection \(P_0\) is independent of \(\tau\) and that \(L(\tau)\) is strictly positive on \(\operatorname{Ran}(\mathbf 1-P_0)\).  Let \(L(\tau)^\dagger\) denote the Moore-Penrose inverse, equal to \(L(\tau)^{-1}\) on \(\operatorname{Ran}(\mathbf 1-P_0)\) and zero on \(\ker L(\tau)\).  Then
\begin{equation}
\label{eq:appD-zeta-variation}
 \frac{d}{d\tau}
 \log\det{}'_{\zeta}L(\tau)
 =\operatorname{Tr}\left(L(\tau)^\dagger L'(\tau)\right).
\end{equation}
\end{theorem}

\begin{proof}
Restrict \(L(\tau)\) to \(\mathscr H_+=\operatorname{Ran}(\mathbf 1-P_0)\).  The restriction \(A(\tau)\) is a \(C^1\) family of positive-definite matrices, and
\begin{equation}
 \det{}'_{\zeta}L(\tau)=\det A(\tau)
\end{equation}
by \eqref{eq:appD-finite-zeta-product}.  Jacobi's determinant formula gives
\begin{equation}
 \frac{d}{d\tau}\log\det A(\tau)
 =\operatorname{Tr}_{\mathscr H_+}\bigl(A(\tau)^{-1}A'(\tau)\bigr).
\end{equation}
Extending \(A(\tau)^{-1}\) by zero on \(\ker L(\tau)\) identifies it with \(L(\tau)^\dagger\), and the trace on \(\mathscr H_+\) equals the full trace of \(L(\tau)^\dagger L'(\tau)\).  This proves \eqref{eq:appD-zeta-variation}.
\end{proof}

For continuum elliptic operators, the finite sum in \eqref{eq:appD-finite-zeta} is replaced by an infinite spectral series.  Meromorphic continuation is then a theorem of elliptic pseudodifferential analysis, not a formal consequence of finite-dimensional algebra.  The required input is stated next in the closed-manifold case.  Seeley constructed complex powers of elliptic operators and established the meromorphic structure of the associated zeta functions \cite{Seeley1967}; Ray and Singer used the resulting determinants in analytic torsion \cite{RaySinger1971}.  Heat-kernel treatments and coefficient formulas are given in \cite{Vassilevich2003}.

\begin{theorem}[Heat expansion for a positive elliptic operator]
\label{thm:appD-elliptic-heat-expansion}
Let \(M\) be a closed smooth manifold of dimension \(n\), let \(E\to M\) be a Hermitian vector bundle, and let \(P\) be a nonnegative self-adjoint elliptic differential operator of positive order \(q\) acting on smooth sections of \(E\).  Then \(e^{-tP}\) is trace class for every \(t>0\), and there exist coefficients \(a_j(P)\) such that, for every \(N\ge0\),
\begin{equation}
\label{eq:appD-elliptic-heat-expansion}
 \operatorname{Tr}(e^{-tP})
 =\sum_{j=0}^{N}a_j(P)t^{(j-n)/q}
 +O\left(t^{(N+1-n)/q}\right)
\end{equation}
as \(t\downarrow0\).  The reduced zeta function
\begin{equation}
\label{eq:appD-elliptic-zeta-series}
 \zeta_P(s)
 =\operatorname{Tr}\bigl((\mathbf 1-P_0)P^{-s}\bigr)
\end{equation}
is initially defined for \(\operatorname{Re}s>n/q\), extends meromorphically to \(\mathbb C\), and is regular at \(s=0\).
\end{theorem}

\begin{proof}
The existence of the heat expansion and of complex powers is the elliptic theorem of Seeley \cite{Seeley1967}.  The meromorphic continuation and regularity at zero follow from the heat expansion by the argument proved in \Cref{prop:appD-Mellin-continuation} below.
\end{proof}

\begin{proposition}[Mellin continuation from a heat expansion]
\label{prop:appD-Mellin-continuation}
Assume that a nonnegative self-adjoint operator \(P\) has discrete spectrum of finite multiplicity, that \(e^{-tP}\) is trace class for \(t>0\), and that the heat trace satisfies \eqref{eq:appD-elliptic-heat-expansion} for every \(N\).  Then, for \(\operatorname{Re}s>n/q\),
\begin{equation}
\label{eq:appD-continuum-Mellin}
 \zeta_P(s)
 =\frac1{\Gamma(s)}
 \int_0^\infty
 t^{s-1}
 \left(\operatorname{Tr}(e^{-tP})-\dim\ker P\right)dt.
\end{equation}
This expression extends meromorphically to \(\mathbb C\), with possible simple poles contained in
\begin{equation}
\label{eq:appD-zeta-pole-set}
 \left\{\frac{n-j}{q}:j\in\mathbb N_0\right\},
\end{equation}
and \(\zeta_P\) is regular at \(s=0\).  More precisely,
\begin{equation}
\label{eq:appD-zeta-zero-value}
 \zeta_P(0)=a_n(P)-\dim\ker P.
\end{equation}
\end{proposition}

\begin{proof}
For \(\operatorname{Re}s>n/q\), the spectral theorem and Tonelli's theorem give \eqref{eq:appD-continuum-Mellin} exactly as in the finite-dimensional proof.  Split the integral at \(t=1\).  The large-time part
\begin{equation}
 \frac1{\Gamma(s)}
 \int_1^\infty t^{s-1}
 \left(\operatorname{Tr}(e^{-tP})-\dim\ker P\right)dt
\end{equation}
is entire because the positive spectrum is bounded away from zero and the integrand decays exponentially.

Fix \(N\ge n\), put \(d_0=\dim\ker P\), and define corrected heat coefficients
\begin{equation}
\label{eq:appD-corrected-heat-coefficients}
 b_j(P)=
 \begin{cases}
 a_j(P),&j\ne n,\\
 a_n(P)-d_0,&j=n.
 \end{cases}
\end{equation}
On \((0,1]\), subtract the first \(N+1\) terms of the small-time expansion of \(\operatorname{Tr}(e^{-tP})-d_0\), namely \(\sum_{j=0}^N b_j(P)t^{(j-n)/q}\).  The remainder contributes a holomorphic function in the half-plane
\begin{equation}
 \operatorname{Re}s>\frac{n-N-1}{q}.
\end{equation}
The subtracted terms contribute
\begin{equation}
\label{eq:appD-Mellin-rational-terms}
 \frac1{\Gamma(s)}
 \sum_{j=0}^{N}
 \frac{b_j(P)}{s+(j-n)/q}.
\end{equation}
As \(N\) is arbitrary, this gives a meromorphic continuation to all \(s\in\mathbb C\), with possible poles contained in \eqref{eq:appD-zeta-pole-set}.  Near \(s=0\), the reciprocal gamma function has the expansion
\begin{equation}
\label{eq:appD-reciprocal-gamma-zero}
 \frac1{\Gamma(s)}=s+O(s^2).
\end{equation}
The unique rational term in \eqref{eq:appD-Mellin-rational-terms} that can have a pole at zero is \(b_n(P)/s\), and the zero in \eqref{eq:appD-reciprocal-gamma-zero} cancels it.  Every other term is holomorphic at zero and is multiplied by a function vanishing there.  Hence \(\zeta_P\) is regular at \(s=0\), and the limiting value is \(b_n(P)=a_n(P)-d_0\), proving \eqref{eq:appD-zeta-zero-value}.
\end{proof}

\begin{definition}[Elliptic zeta determinant]
\label{def:appD-elliptic-zeta-determinant}
Under the hypotheses of \Cref{thm:appD-elliptic-heat-expansion}, the reduced zeta determinant of \(P\) is
\begin{equation}
\label{eq:appD-elliptic-zeta-determinant}
 \det{}'_{\zeta}P
 =\exp[-\zeta_P'(0)].
\end{equation}
\end{definition}

The determinant in \eqref{eq:appD-elliptic-zeta-determinant} is a global spectral invariant of an already constructed elliptic operator.  Neither the finite-dimensional identity \eqref{eq:appD-finite-zeta-product} nor the continuum meromorphic continuation in \Cref{thm:appD-elliptic-heat-expansion} supplies a probability measure, proves reflection positivity, controls an interacting renormalization-group trajectory, or establishes a physical Hamiltonian gap.  Its legitimate role in the present framework is diagnostic and perturbative: it records the nonzero spectrum of a fluctuation operator and supports local heat-kernel expansions once the operator, its domain, and its geometric background have been defined independently.

\section{Dirichlet forms, Poincar\'e inequalities and localization}
\label{app:forms}
\bookmark[level=1,dest=appendix.T]{Appendix T. Dirichlet forms, Poincar\'e inequalities and localization}
The purpose of this appendix is to collect, in a single self-contained framework, the functional-analytic tools by which positivity of a transfer operator is converted into a coercive quadratic form, local coercivity estimates are assembled into a global spectral gap, and low-energy sectors are isolated without losing control of the full operator.  The results are stated for general Hilbert spaces, probability spaces, reversible Markov kernels, and closed nonnegative forms.  Their later gauge-theoretic application enters only through the verification of the hypotheses, most notably the construction of the physical Hilbert space, the identification of the vacuum subspace, and uniform estimates in volume and lattice spacing.  The abstract arguments themselves are independent of the Yang-Mills dynamics.  Standard background on closed forms and symmetric Markov processes may be found in \cite{Kato1995,FukushimaOshimaTakeda2011,ReedSimonI1980}; the isoperimetric and decomposition principles used below are related to \cite{Cheeger1970,r79,r77,r78}, while the localization and Feshbach methods are discussed in \cite{r80,r81}. 
Let $\mathcal H$ be a complex Hilbert space with inner product linear in the second variable.  A sesquilinear form $\mathcal E$ on a dense linear subspace $\mathcal D(\mathcal E)\subset\mathcal H$ is called symmetric and nonnegative when
\begin{equation}
 \mathcal E(u,v)=\overline{\mathcal E(v,u)},
 \qquad
 \mathcal E(u,u)\ge0
 \label{eq:appE-symmetric-nonnegative}
\end{equation}
for all $u,v\in\mathcal D(\mathcal E)$.  The form norm is
\begin{equation}
 \|u\|_{\mathcal E,1}^{2}
 =\mathcal E(u,u)+\|u\|_{\mathcal H}^{2}.
 \label{eq:appE-form-norm}
\end{equation}
The form is closed when $\mathcal D(\mathcal E)$ is complete for this norm.

\Dtopic{technical.60}{Dirichlet forms and physical spectral gaps}
\begin{definition}[Closed nonnegative form and Dirichlet form]
\label{def:appE-closed-Dirichlet-form}
Let $(X,\mathcal F,\mu)$ be a probability space.  A closed symmetric nonnegative form $(\mathcal E,\mathcal D(\mathcal E))$ on $L^{2}(\mu)$ is a Dirichlet form if, for every real-valued $u\in\mathcal D(\mathcal E)$, the normal contraction
\begin{equation}
 C(u)=\min\{1,\max\{u,0\}\}
 \label{eq:appE-normal-contraction}
\end{equation}
belongs to $\mathcal D(\mathcal E)$ and satisfies
\begin{equation}
 \mathcal E(C(u),C(u))\le\mathcal E(u,u).
 \label{eq:appE-Markov-property}
\end{equation}
\end{definition}

The operator representation of a closed form is the basic bridge between variational estimates and spectral theory.  For completeness, the construction is included.

\begin{theorem}[First representation theorem]
\label{thm:appE-first-representation}
Let $(\mathcal E,\mathcal D(\mathcal E))$ be a densely defined closed symmetric nonnegative form on $\mathcal H$.  Then there exists a unique nonnegative self-adjoint operator $A$ such that
\begin{equation}
 \mathcal D(\mathcal E)=\mathcal D(A^{1/2})
 \label{eq:appE-form-domain-square-root}
\end{equation}
and
\begin{equation}
 \mathcal E(u,v)
 =\langle A^{1/2}u,A^{1/2}v\rangle,
 \qquad
 u,v\in\mathcal D(\mathcal E).
 \label{eq:appE-form-representation}
\end{equation}
Moreover, $u\in\mathcal D(A)$ and $Au=f$ if and only if $u\in\mathcal D(\mathcal E)$ and
\begin{equation}
 \mathcal E(u,v)=\langle f,v\rangle
 \qquad
 (v\in\mathcal D(\mathcal E)).
 \label{eq:appE-operator-form-characterization}
\end{equation}
\end{theorem}

\begin{proof}
Equip $\mathcal D(\mathcal E)$ with the Hilbert inner product
\begin{equation}
 \mathcal E_{1}(u,v)
 =\mathcal E(u,v)+\langle u,v\rangle.
 \label{eq:appE-shifted-form}
\end{equation}
For each $f\in\mathcal H$, the functional $v\mapsto\langle f,v\rangle$ is continuous on $(\mathcal D(\mathcal E),\mathcal E_{1})$, because
\begin{equation}
 |\langle f,v\rangle|
 \le\|f\|\,\|v\|
 \le\|f\|\,\|v\|_{\mathcal E,1}.
 \label{eq:appE-Riesz-bound}
\end{equation}
The Riesz representation theorem therefore gives a unique vector $R_{1}f\in\mathcal D(\mathcal E)$ such that
\begin{equation}
 \mathcal E_{1}(R_{1}f,v)=\langle f,v\rangle
 \qquad
 (v\in\mathcal D(\mathcal E)).
 \label{eq:appE-R1-definition}
\end{equation}
The map $R_{1}:\mathcal H\to\mathcal H$ is bounded, self-adjoint, positive, and satisfies $0\le R_{1}\le I$.  Indeed, taking $v=R_{1}f$ in \eqref{eq:appE-R1-definition} yields
\begin{equation}
 \|R_{1}f\|^{2}
 \le\mathcal E_{1}(R_{1}f,R_{1}f)
 =\langle f,R_{1}f\rangle,
 \label{eq:appE-R1-positive-contraction}
\end{equation}
which implies positivity and contractivity.  If $f,g\in\mathcal H$, then
\begin{align}
 \langle f,R_{1}g\rangle
 &=\mathcal E_{1}(R_{1}f,R_{1}g)
 =\langle R_{1}f,g\rangle,
 \label{eq:appE-R1-selfadjoint}
\end{align}
so $R_{1}$ is self-adjoint.  If $R_{1}f=0$, then \eqref{eq:appE-R1-definition} gives $\langle f,v\rangle=0$ for every $v\in\mathcal D(\mathcal E)$; density of the form domain implies $f=0$.  Thus $R_{1}$ is injective.  Its range is dense because
\begin{equation}
 \overline{\operatorname{Ran}R_{1}}
 =\ker R_{1}^{\perp}
 =\mathcal H.
 \label{eq:appE-R1-dense-range}
\end{equation}
Define
\begin{equation}
 A=R_{1}^{-1}-I,
 \qquad
 \mathcal D(A)=\operatorname{Ran}R_{1}.
 \label{eq:appE-A-from-resolvent}
\end{equation}
The spectral theorem for the bounded positive injective self-adjoint operator $R_{1}$ shows that $R_{1}^{-1}$ is self-adjoint on its natural domain and has spectrum contained in $[1,\infty)$.  Consequently $A$ is nonnegative and self-adjoint.  If $u=R_{1}f$, then \eqref{eq:appE-R1-definition} gives
\begin{equation}
 \mathcal E(u,v)+\langle u,v\rangle
 =\langle f,v\rangle
 =\langle (A+I)u,v\rangle,
 \label{eq:appE-A-form-identity}
\end{equation}
whence
\begin{equation}
 \mathcal E(u,v)=\langle Au,v\rangle
 \qquad
 (u\in\mathcal D(A),\ v\in\mathcal D(\mathcal E)).
 \label{eq:appE-A-rep-on-domain}
\end{equation}
This proves \eqref{eq:appE-operator-form-characterization}.  Conversely, if $u\in\mathcal D(\mathcal E)$ and \eqref{eq:appE-operator-form-characterization} holds, then
\begin{equation}
 \mathcal E_{1}(u,v)=\langle f+u,v\rangle,
 \label{eq:appE-converse-Riesz}
\end{equation}
so uniqueness in the Riesz representation gives $u=R_{1}(f+u)$.  Hence $u\in\operatorname{Ran}R_{1}=\mathcal D(A)$ and $Au=f$.

It remains to identify the full form domain.  First, $\mathcal D(A)=\operatorname{Ran}R_1$ is dense in $\mathcal D(\mathcal E)$ for the form norm.  Indeed, if $w\in\mathcal D(\mathcal E)$ is orthogonal to $\operatorname{Ran}R_1$ in the inner product $\mathcal E_1$, then for every $f\in\mathcal H$,
\begin{equation}
 \mathcal E_1(w,R_1f)
 =\overline{\mathcal E_1(R_1f,w)}
 =\overline{\langle f,w\rangle}
 =\langle w,f\rangle
 =0.
 \label{eq:appE-form-density-range}
\end{equation}
Hence $w=0$, proving form-norm density.  The spectral theorem gives
\begin{equation}
 R_{1}=(A+I)^{-1}.
 \label{eq:appE-R1-resolvent}
\end{equation}
For $u\in\mathcal D(A)$, \eqref{eq:appE-A-rep-on-domain} and the spectral theorem imply
\begin{equation}
 \|u\|_{\mathcal E,1}^{2}
 =\langle (A+I)u,u\rangle
 =\|(A+I)^{1/2}u\|^{2}.
 \label{eq:appE-form-graph-norm}
\end{equation}
The operator domain $\mathcal D(A)$ is a core for $(A+I)^{1/2}$: if $u\in\mathcal D((A+I)^{1/2})$ and $E_A$ is the spectral measure of $A$, then
\begin{equation}
 u_n=E_A([0,n])u
 \label{eq:appE-spectral-cutoff-core}
\end{equation}
belongs to $\mathcal D(A)$ and converges to $u$ in the norm of $(A+I)^{1/2}$.  Therefore the completion of $\mathcal D(A)$ for the form norm is $\mathcal D((A+I)^{1/2})=\mathcal D(A^{1/2})$.  Since $\mathcal D(\mathcal E)$ is already complete for the same norm and contains $\mathcal D(A)$ densely by the preceding construction, \eqref{eq:appE-form-domain-square-root} follows.  Polarization of \eqref{eq:appE-A-rep-on-domain} and continuity in the form norm give \eqref{eq:appE-form-representation}.  Uniqueness of $A$ follows from uniqueness of $R_{1}$ in \eqref{eq:appE-R1-definition}.
\end{proof}

For a Dirichlet form, the semigroup and resolvent generated by the associated operator are sub-Markovian.  Conversely, the sub-Markov property of the semigroup or resolvent characterizes the Markov property of the form.  This is the Beurling-Deny correspondence in the symmetric setting; the precise equivalence, including the extension from real to complex forms, is given in \cite[Theorems~1.3.1 and~1.4.1]{FukushimaOshimaTakeda2011}.  In all applications below the form is already presented either as a gradient form or as a symmetric jump form, for which the Markov property follows directly from the contraction inequality
\begin{equation}
 |C(a)-C(b)|\le|a-b|
 \label{eq:appE-normal-contraction-Lipschitz}
\end{equation}
for every normal contraction $C:\mathbb R\to\mathbb R$.

Let $A\ge0$ be self-adjoint and let
\begin{equation}
 P_{0}=\mathbf 1_{\{0\}}(A)
 \label{eq:appE-vacuum-projection}
\end{equation}
be the orthogonal projection onto $\ker A$.

\begin{proposition}[Rayleigh characterization]
\label{prop:rayleigh-app}
Assume $(I-P_{0})\mathcal H\neq\{0\}$.  The optimal constant $m\ge0$ in
\begin{equation}
 \|A^{1/2}u\|^{2}
 \ge m\|(I-P_{0})u\|^{2},
 \qquad
 u\in\mathcal D(A^{1/2}),
 \label{eq:form-poincare-app}
\end{equation}
is
\begin{equation}
 m=\inf\bigl(\operatorname{spec}(A)\setminus\{0\}\bigr),
 \label{eq:rayleigh-bottom-app}
\end{equation}
with the convention $\inf\varnothing=+\infty$; in particular, the value is $0$ when the positive spectrum accumulates at the origin.  If $(I-P_{0})\mathcal H=\{0\}$, every nonnegative constant is admissible in \eqref{eq:form-poincare-app}, and the optimal extended value is $+\infty$.
\end{proposition}

\begin{proof}
Let $E_A$ denote the spectral measure of $A$.  If
\begin{equation}
 \operatorname{spec}(A)\subset\{0\}\cup[m,\infty),
 \label{eq:appE-spectrum-gap-inclusion}
\end{equation}
then, for every $u\in\mathcal D(A^{1/2})$,
\begin{align}
 \|A^{1/2}u\|^{2}
 &=\int_{[0,\infty)}\lambda\,\dd\langle u,E_A(\lambda)u\rangle \\
 &\ge m\int_{(0,\infty)}\dd\langle u,E_A(\lambda)u\rangle
 =m\|(I-P_{0})u\|^{2}.
 \label{eq:appE-spectral-gap-implies-form}
\end{align}
Conversely, suppose \eqref{eq:form-poincare-app} holds with constant $m$.  If $0<r<m$ and $E_A((0,r))\neq0$, choose a unit vector $u$ in the range of this spectral projection.  Then $P_{0}u=0$ and
\begin{equation}
 \|A^{1/2}u\|^{2}
 =\int_{(0,r)}\lambda\,\dd\langle u,E_A(\lambda)u\rangle
 \le r<m,
 \label{eq:appE-spectral-contradiction}
\end{equation}
contradicting \eqref{eq:form-poincare-app}.  Thus the largest admissible $m$ is exactly \eqref{eq:rayleigh-bottom-app}.
\end{proof}

\begin{theorem}[Equivalent formulations of a spectral gap]
\label{thm:appE-gap-equivalences}
Let $A\ge0$ be self-adjoint on $\mathcal H$, let $P_{0}$ be given by \eqref{eq:appE-vacuum-projection}, and let $m>0$.  The following assertions are equivalent:
\begin{equation}
 \operatorname{spec}(A)\subset\{0\}\cup[m,\infty),
 \label{eq:appE-gap-equivalence-spectrum}
\end{equation}
\begin{equation}
 \|A^{1/2}u\|^{2}
 \ge m\|(I-P_{0})u\|^{2}
 \quad
 (u\in\mathcal D(A^{1/2})),
 \label{eq:appE-gap-equivalence-form}
\end{equation}
\begin{equation}
 \|e^{-tA}(I-P_{0})\|
 \le e^{-mt}
 \quad
 (t\ge0),
 \label{eq:appE-gap-equivalence-semigroup}
\end{equation}
and
\begin{equation}
 \|(A+\alpha)^{-1}(I-P_{0})\|
 \le\frac1{m+\alpha}
 \quad
 (\alpha>0).
 \label{eq:appE-gap-equivalence-resolvent}
\end{equation}
\end{theorem}

\begin{proof}
The equivalence of \eqref{eq:appE-gap-equivalence-spectrum} and \eqref{eq:appE-gap-equivalence-form} is Proposition~\ref{prop:rayleigh-app}.  If \eqref{eq:appE-gap-equivalence-spectrum} holds, functional calculus gives
\begin{equation}
 \|e^{-tA}(I-P_{0})\|
 =\sup_{\lambda\in\operatorname{spec}(A)\setminus\{0\}}e^{-t\lambda}
 \le e^{-mt},
 \label{eq:appE-semigroup-functional-calculus}
\end{equation}
which proves \eqref{eq:appE-gap-equivalence-semigroup}.  Conversely, if \eqref{eq:appE-gap-equivalence-semigroup} holds and $E_A((0,m-\varepsilon))\neq0$ for some $\varepsilon>0$, a unit vector $u$ in that spectral subspace satisfies
\begin{equation}
 \|e^{-tA}u\|
 \ge e^{-(m-\varepsilon)t},
 \label{eq:appE-semigroup-gap-contradiction}
\end{equation}
whereas \eqref{eq:appE-gap-equivalence-semigroup} gives $\|e^{-tA}u\|\le e^{-mt}$, a contradiction for every $t>0$.  Thus \eqref{eq:appE-gap-equivalence-semigroup} implies \eqref{eq:appE-gap-equivalence-spectrum}.

The resolvent identity follows similarly:
\begin{equation}
 \|(A+\alpha)^{-1}(I-P_{0})\|
 =\sup_{\lambda\in\operatorname{spec}(A)\setminus\{0\}}
 \frac1{\lambda+\alpha}.
 \label{eq:appE-resolvent-functional-calculus}
\end{equation}
Hence \eqref{eq:appE-gap-equivalence-spectrum} implies \eqref{eq:appE-gap-equivalence-resolvent}.  If the latter holds while $E_A((0,m-\varepsilon))\neq0$, a unit vector in that spectral subspace gives
\begin{equation}
 \|(A+\alpha)^{-1}u\|
 \ge\frac1{m-\varepsilon+\alpha}
 >\frac1{m+\alpha},
 \label{eq:appE-resolvent-gap-contradiction}
\end{equation}
contradicting \eqref{eq:appE-gap-equivalence-resolvent}.  This completes the equivalence.
\end{proof}

\begin{corollary}[Reduced susceptibility bound]
\label{cor:appE-susceptibility}
Under the equivalent conditions of Theorem~\ref{thm:appE-gap-equivalences}, the reduced inverse
\begin{equation}
 A^{-1}_{\perp}
 =\int_{[m,\infty)}\lambda^{-1}\,\dd E_A(\lambda)
 \label{eq:appE-reduced-inverse}
\end{equation}
is a bounded operator on $(I-P_{0})\mathcal H$ satisfying
\begin{equation}
 \|A^{-1}_{\perp}\|\le\frac1m.
 \label{eq:appE-reduced-inverse-bound}
\end{equation}
In particular,
\begin{equation}
 \int_{0}^{\infty}
 \langle u,e^{-tA}u\rangle\,\dd t
 =\langle u,A^{-1}_{\perp}u\rangle
 \le\frac1m\|u\|^{2}
 \label{eq:appE-integrated-correlation-bound}
\end{equation}
for every $u\perp\ker A$.
\end{corollary}

\begin{proof}
The norm estimate is immediate from the spectral support $[m,\infty)$.  For $u\perp\ker A$, Tonelli's theorem applies to the positive spectral measure of $u$ and gives
\begin{align}
 \int_{0}^{\infty}\langle u,e^{-tA}u\rangle\,\dd t
 &=\int_{[m,\infty)}
 \left(\int_{0}^{\infty}e^{-t\lambda}\,\dd t\right)
 \dd\langle u,E_A(\lambda)u\rangle \\
 &=\int_{[m,\infty)}\lambda^{-1}\,
 \dd\langle u,E_A(\lambda)u\rangle,
 \label{eq:appE-susceptibility-spectral-proof}
\end{align}
which is \eqref{eq:appE-integrated-correlation-bound}.
\end{proof} 
Let $(X,\mathcal F,\mu)$ be a probability space.  For $f\in L^2(\mu)$, write
\begin{equation}
 \mu(f)=\int_X f\,\dd\mu,
 \qquad
 \operatorname{Var}_{\mu}(f)
 =\int_X|f-\mu(f)|^2\,\dd\mu
 =\inf_{c\in\mathbb C}\int_X|f-c|^2\,\dd\mu.
 \label{eq:appE-variance-definition}
\end{equation}
Suppose $T$ is a bounded self-adjoint integral operator on $L^{2}(\mu)$ with measurable symmetric kernel $k:X\times X\to[0,\infty)$:
\begin{equation}
 (Tf)(x)=\int_X k(x,y)f(y)\,\mu(\dd y),
 \qquad
 k(x,y)=k(y,x)
 \label{eq:appE-positive-kernel-operator}
\end{equation}
for $\mu\otimes\mu$-almost every $(x,y)$.  Assume there is a strictly positive function $\Omega\in L^{2}(\mu)$ such that
\begin{equation}
 T\Omega=\Omega,
 \qquad
 \|\Omega\|_{L^{2}(\mu)}=1.
 \label{eq:appE-ground-state-assumption}
\end{equation}
Define
\begin{equation}
 \pi(\dd x)=\Omega(x)^{2}\mu(\dd x)
 \label{eq:appE-ground-state-measure}
\end{equation}
and let $U_{\Omega}:L^{2}(\pi)\to L^{2}(\mu)$ be multiplication by $\Omega$.

\begin{theorem}[Ground-state transform]
\label{thm:appE-ground-state-transform}
The operator $U_{\Omega}$ is unitary.  The conjugate operator
\begin{equation}
 P=U_{\Omega}^{-1}TU_{\Omega}
 \label{eq:appE-Doob-transform}
\end{equation}
is a self-adjoint Markov operator on $L^{2}(\pi)$.  Its transition kernel is
\begin{equation}
 P(x,\dd y)
 =\frac{\Omega(y)}{\Omega(x)}k(x,y)\mu(\dd y),
 \label{eq:appE-Markov-transition}
\end{equation}
and the symmetric edge measure is
\begin{equation}
 Q(\dd x,\dd y)
 =\pi(\dd x)P(x,\dd y)
 =\Omega(x)\Omega(y)k(x,y)
 \mu(\dd x)\mu(\dd y).
 \label{eq:appE-symmetric-edge-measure}
\end{equation}
For every $f\in L^{2}(\pi)$,
\begin{equation}
 \langle f,(I-P)f\rangle_{L^{2}(\pi)}
 =\frac12\int_{X\times X}|f(x)-f(y)|^{2}
 Q(\dd x,\dd y).
 \label{eq:ground-form-kernel}
\end{equation}
Consequently $I-P$ is the operator associated with a bounded Dirichlet form.
\end{theorem}

\begin{proof}
By \eqref{eq:appE-ground-state-measure},
\begin{equation}
 \|U_{\Omega}f\|_{L^{2}(\mu)}^{2}
 =\int|\Omega f|^{2}\dd\mu
 =\int|f|^{2}\dd\pi,
 \label{eq:appE-ground-state-unitary}
\end{equation}
so $U_{\Omega}$ is isometric.  Since $\Omega>0$ almost everywhere, every $g\in L^{2}(\mu)$ can be written $g=\Omega f$ with $f=g/\Omega\in L^{2}(\pi)$; hence $U_{\Omega}$ is onto and therefore unitary.

For bounded measurable $f$, \eqref{eq:appE-positive-kernel-operator} gives
\begin{align}
 (Pf)(x)
 &=\Omega(x)^{-1}T(\Omega f)(x) \\
 &=\int_X\frac{\Omega(y)}{\Omega(x)}k(x,y)f(y)\mu(\dd y),
 \label{eq:appE-ground-state-kernel-computation}
\end{align}
which proves \eqref{eq:appE-Markov-transition}.  Setting $f=1$ and using $T\Omega=\Omega$ yields $P1=1$, while nonnegativity of $k$ shows that $P$ preserves nonnegative functions.  Thus $P$ is Markov.  Jensen's inequality for the probability kernel in \eqref{eq:appE-Markov-transition} gives $|Pf|^{2}\le P(|f|^{2})$ almost everywhere.  Integration against the invariant measure $\pi$ therefore yields $\|Pf\|_{2}\le\|f\|_{2}$, so $P$ is a contraction on $L^{2}(\pi)$.  Self-adjointness follows from unitary equivalence with $T$.  Equation \eqref{eq:appE-symmetric-edge-measure} is symmetric because $k$ is symmetric.

Using $P1=1$ and reversibility,
\begin{align}
 \frac12\int|f(x)-f(y)|^{2}\dd Q
 &=\frac12\int\bigl(|f(x)|^{2}+|f(y)|^{2}
 -2\operatorname{Re}(\overline{f(x)}f(y))\bigr)\dd Q \\
 &=\|f\|_{L^{2}(\pi)}^{2}
 -\operatorname{Re}\langle f,Pf\rangle_{L^{2}(\pi)}.
 \label{eq:appE-jump-form-expansion}
\end{align}
Since $P$ is self-adjoint, $\langle f,Pf\rangle$ is real, so the right-hand side is $\langle f,(I-P)f\rangle$.  This proves \eqref{eq:ground-form-kernel}.  If $C$ is a normal contraction, then
\begin{equation}
 |C(f(x))-C(f(y))|
 \le|f(x)-f(y)|,
 \label{eq:appE-jump-Markov-contraction}
\end{equation}
so the jump form satisfies the Markov property and is a Dirichlet form.
\end{proof}

\begin{definition}[Irreducibility]
\label{def:appE-irreducibility}
A reversible Markov kernel $P$ with invariant probability measure $\pi$ is irreducible if every measurable set $A$ satisfying
\begin{equation}
 P1_A=1_A
 \quad\pi\text{-almost everywhere}
 \label{eq:appE-invariant-set}
\end{equation}
has $\pi(A)\in\{0,1\}$.
\end{definition}

\begin{proposition}[Kernel of an irreducible jump form]
\label{prop:appE-jump-kernel-constants}
Let $P$ be reversible and let $\mathcal E_P$ denote the form in \eqref{eq:ground-form-kernel}.  If $P$ is irreducible, then
\begin{equation}
 \ker(I-P)=\{\text{constant functions}\}.
 \label{eq:appE-Markov-kernel-constants}
\end{equation}
Conversely, if \eqref{eq:appE-Markov-kernel-constants} holds, then $P$ is irreducible.
\end{proposition}

\begin{proof}
If $\mathcal E_P(f,f)=0$, then \eqref{eq:ground-form-kernel} implies
\begin{equation}
 f(x)=f(y)
 \quad\text{for }Q\text{-almost every }(x,y).
 \label{eq:appE-edgewise-constant}
\end{equation}
For each rational $r$, let $A_r=\{x:\operatorname{Re}f(x)>r\}$.  Equation \eqref{eq:appE-edgewise-constant} gives $Q(A_r,A_r^{c})=0$.  Symmetry of $Q$ then implies
\begin{equation}
 P(x,A_r^{c})=0\quad\text{for }\pi\text{-almost every }x\in A_r,
 \qquad
 P(x,A_r)=0\quad\text{for }\pi\text{-almost every }x\in A_r^{c}.
 \label{eq:appE-level-set-invariant}
\end{equation}
Thus $P1_{A_r}=1_{A_r}$ almost everywhere.  Irreducibility forces $\pi(A_r)\in\{0,1\}$ for every rational $r$, which implies that $\operatorname{Re}f$ is almost surely constant.  The same argument applied to $\operatorname{Im}f$ proves that $f$ is constant.  Constants plainly lie in the kernel because $P1=1$.

Conversely, if $A$ satisfies \eqref{eq:appE-invariant-set}, then $(I-P)1_A=0$.  By \eqref{eq:appE-Markov-kernel-constants}, $1_A$ is almost surely constant, so $\pi(A)$ is zero or one.
\end{proof}

\begin{definition}[Poincar\'e constant]
\label{def:appE-Poincare-constant}
For an irreducible reversible Markov operator $P$, the Poincar\'e constant is
\begin{equation}
 \lambda(P)
 =\inf\left\{
 \frac{\langle f,(I-P)f\rangle_{L^{2}(\pi)}}
 {\operatorname{Var}_{\pi}(f)}:
 f\in L^{2}(\pi),\ \operatorname{Var}_{\pi}(f)>0
 \right\}.
 \label{eq:appE-Poincare-constant}
\end{equation}
For a nonempty set of tests, $\lambda(P)$ is the greatest real constant such that
\begin{equation}
 \lambda(P)\operatorname{Var}_{\pi}(f)
 \le\langle f,(I-P)f\rangle.
 \label{eq:markov-poincare-app}
\end{equation}
\end{definition}

\begin{corollary}[Transfer gap and physical energy]
\label{cor:appE-transfer-gap-physical-energy}
In the setting of Theorem~\ref{thm:appE-ground-state-transform}, assume $T\ge0$ and that the eigenvalue $1$ is simple. Suppose first that some $f\in L^2(\pi)$ has positive variance. Let
\begin{equation}
 \lambda=\lambda(P).
 \label{eq:appE-transfer-Poincare-gap}
\end{equation}
Then $0\le\lambda\le1$ and
\begin{equation}
 \operatorname{spec}(T)\setminus\{1\}
 \subset[0,1-\lambda].
 \label{eq:appE-transfer-spectrum-gap}
\end{equation}
If $T=e^{-aH}$ for $a>0$ and $H$ nonnegative self-adjoint, then $\lambda<1$, the positive spectrum of $H$ is nonempty, and its infimum is
\begin{equation}
 m_H=-\frac1a\log(1-\lambda).
 \label{eq:appE-physical-gap-transfer-gap}
\end{equation}
For every $a>0$ the time-normalized transfer form satisfies
\begin{equation}
 \frac1a\langle f,(I-P)f\rangle
 \ge\frac{\lambda}{a}\operatorname{Var}_{\pi}(f).
 \label{eq:appE-time-normalized-Poincare}
\end{equation}
If every test has zero variance, then $T=I$ and the variational set is empty. In any such heat representation the positive energy spectrum is also empty. The corresponding extended infima are $+\infty$.
\end{corollary}

\begin{proof}
The unitary $U_\Omega$ sends constants to the vacuum line and mean-zero vectors to $\Omega^\perp$. By simplicity $\mathbb C\Omega$ is the entire fixed space. Write $T_0$ for the restriction to $\Omega^\perp$. Centering a test leaves its energy unchanged and makes its squared norm equal to its variance. If some variance is positive, the Rayleigh principle gives $1-\lambda=\|T_0\|$ since $0\le T_0\le I$. The spectral inclusion follows by orthogonal decomposition. In a heat representation $\ker H=\mathbb C\Omega$. The nonzero orthogonal complement reduces $H$ and carries an injective heat operator. Spectral calculus gives
\begin{equation}
 0<\|T_0\|=\sup_{E\in\operatorname{spec}(H)\cap(0,\infty)}e^{-aE}
 = e^{-a m_H}.
\end{equation}
This proves the exact logarithmic identity even when the positive spectrum accumulates at zero. Dividing \eqref{eq:markov-poincare-app} by $a$ gives the form bound. If all variances vanish, the space consists of constants in the Markov representation and hence of vacuum vectors in the original representation, which gives the empty-set alternative.
\end{proof}

The next two results record stability mechanisms that are repeatedly used in local-coordinate and block decompositions.  Tensorization is treated in the form required for independent reference measures; bounded perturbation is the Poincar\'e part of the Holley-Stroock comparison principle \cite{HolleyStroock1987,BakryGentilLedoux2014}.

\Dtopic{technical.61}{Variance decomposition and conductance}
\begin{theorem}[Tensorization of Poincar\'e inequalities]
\label{thm:appE-Poincare-tensorization}
For $i=1,\ldots,n$, let $(X_i,\mathcal F_i,\mu_i)$ be probability spaces and let $(\mathcal E_i,\mathcal D(\mathcal E_i))$ be Dirichlet forms on $L^{2}(\mu_i)$ satisfying
\begin{equation}
 \operatorname{Var}_{\mu_i}(g)
 \le\lambda_i^{-1}\mathcal E_i(g,g)
 \label{eq:appE-factor-Poincare}
\end{equation}
for some $\lambda_i>0$.  Let $\mu=\bigotimes_{i=1}^{n}\mu_i$.  For $x_{\widehat i}=(x_j)_{j\ne i}$, write
\begin{equation}
 f_{x_{\widehat i}}(u)
 =f(x_1,\ldots,x_{i-1},u,x_{i+1},\ldots,x_n).
 \label{eq:appE-fiber-function}
\end{equation}
For $f\in L^2(\mu)$, extend each factor energy by $+\infty$
outside its form domain and use the nonnegative lower integral in
\begin{equation}
 \mathcal E^{\otimes}(f,f)
 =\sum_{i=1}^{n}
 \int_{\prod_{j\ne i}X_j}
 \mathcal E_i(f_{x_{\widehat i}},f_{x_{\widehat i}})
 \prod_{j\ne i}\mu_j(\dd x_j).
 \label{eq:appE-product-form}
\end{equation}
If the extended section energies are measurable up to null sets in
the remaining variables, \eqref{eq:appE-product-form} is finite if
and only if each section belongs to its factor domain almost
everywhere and its energy is integrable. On this form domain, and
in the extended sense for every bounded measurable cylinder,
\begin{equation}
 \operatorname{Var}_{\mu}(f)
 \le\frac1{\min_i\lambda_i}\mathcal E^{\otimes}(f,f).
 \label{eq:appE-tensorized-Poincare}
\end{equation}
The inequality extends to any closed realization with a form-norm dense core on which the energy agrees with \eqref{eq:appE-product-form}.
\end{theorem}

\begin{proof}
Each summand in \eqref{eq:appE-product-form} is nonnegative.
For measurable extended section energies, a finite sum forces
each integrand to be finite almost everywhere. This gives section
membership, and the ordinary energy then agrees almost everywhere
with the extended one and is integrable. Conversely, integrability
and section membership give a finite sum.

We now prove the variance tensorization inequality
\begin{equation}
 \operatorname{Var}_{\mu}(f)
 \le\sum_{i=1}^{n}
 \int_{\prod_{j\ne i}X_j}
 \operatorname{Var}_{\mu_i}(f_{x_{\widehat i}})
 \prod_{j\ne i}\mu_j(\dd x_j).
 \label{eq:appE-Efron-Stein}
\end{equation}
The proof is by induction on $n$.  The assertion is an equality for $n=1$.  For the induction step, write $x'=(x_2,\ldots,x_n)$ and apply the law of total variance with respect to $x'$:
\begin{equation}
 \operatorname{Var}_{\mu}(f)
 =\int\operatorname{Var}_{\mu_1}(f_{x'})\,\mu'(\dd x')
 +\operatorname{Var}_{\mu'}(g),
 \qquad
 g(x')=\int f(x_1,x')\,\mu_1(\dd x_1),
 \label{eq:appE-tensorization-induction-start}
\end{equation}
where $\mu'=\bigotimes_{j=2}^{n}\mu_j$.  By the induction hypothesis,
\begin{equation}
 \operatorname{Var}_{\mu'}(g)
 \le\sum_{i=2}^{n}
 \int\operatorname{Var}_{\mu_i}(g_{x_{\widehat i}})
 \prod_{\substack{j\ne i\\j\ge2}}\mu_j(\dd x_j).
 \label{eq:appE-tensorization-induction-hypothesis}
\end{equation}
For fixed values of all coordinates except $x_1$ and $x_i$, Jensen's inequality gives
\begin{align}
 \operatorname{Var}_{\mu_i}
 \left(\int f(x_1,\cdot)\,\mu_1(\dd x_1)\right)
 &\le\int
 \operatorname{Var}_{\mu_i}(f(x_1,\cdot))
 \mu_1(\dd x_1).
 \label{eq:appE-tensorization-Jensen}
\end{align}
Substitution into \eqref{eq:appE-tensorization-induction-hypothesis}, followed by Fubini's theorem, proves \eqref{eq:appE-Efron-Stein}.  Applying \eqref{eq:appE-factor-Poincare} in almost every fiber, with the inequality automatic at infinite energy, yields
\begin{align}
 \operatorname{Var}_{\mu}(f)
 &\le\sum_{i=1}^{n}\lambda_i^{-1}
 \int \mathcal E_i(f_{x_{\widehat i}},f_{x_{\widehat i}})
 \prod_{j\ne i}\mu_j(\dd x_j) \\
 &\le\frac1{\min_i\lambda_i}\mathcal E^{\otimes}(f,f),
 \label{eq:appE-tensorization-proof}
\end{align}
which is \eqref{eq:appE-tensorized-Poincare}.  For the closed realization, approximate $f$ by elements of the stated core in the form norm.  Variance converges by $L^2(\mu)$ convergence.  The energy also converges, since it is the squared form norm minus the squared $L^2(\mu)$ norm.
\end{proof}

\begin{theorem}[Bounded perturbation]
\label{thm:appE-bounded-perturbation}
Let $\mu$ and $\nu$ be equivalent probability measures on the same measurable space, and write
\begin{equation}
 h\equiv\frac{\dd\nu}{\dd\mu}.
 \label{eq:appE-density-h}
\end{equation}
Assume
\begin{equation}
 0<h_-\le h\le h_+<\infty
 \quad\mu\text{-almost everywhere}.
 \label{eq:appE-density-bounds}
\end{equation}
Let $\mathcal E_{\mu}$ and $\mathcal E_{\nu}$ be nonnegative symmetric forms
on their respective $L^2$ spaces with a common form core $\mathcal C$.
Assume that for every $f\in\mathcal C$,
\begin{equation}
 \mathcal E_{\mu}(f,f)
 \le h_-^{-1}\mathcal E_{\nu}(f,f).
 \label{eq:appE-form-density-comparison}
\end{equation}
If, for some $\lambda>0$ and every $f\in\mathcal D(\mathcal E_\mu)$,
\begin{equation}
 \operatorname{Var}_{\mu}(f)
 \le\lambda^{-1}\mathcal E_{\mu}(f,f),
 \label{eq:appE-reference-Poincare}
\end{equation}
then for every $f\in\mathcal D(\mathcal E_\nu)$,
\begin{equation}
 \operatorname{Var}_{\nu}(f)
 \le\frac{h_+}{h_-\lambda}\mathcal E_{\nu}(f,f).
 \label{eq:appE-perturbed-Poincare}
\end{equation}
In particular, suppose $\nu=Z^{-1}e^{-W}\mu$ for a bounded measurable real
potential $W$, and the forms on $\mathcal C$ integrate the same nonnegative
carr\'e du champ against the respective measures. Then
\begin{equation}
 \operatorname{Var}_{\nu}(f)
 \le\frac{e^{\operatorname{osc}W}}{\lambda}
 \mathcal E_{\nu}(f,f).
 \label{eq:appE-Holley-Stroock-Poincare}
\end{equation}
\end{theorem}

\begin{proof}
For $f\in\mathcal C$ the variational formula for variance gives
\begin{align}
 \operatorname{Var}_{\nu}(f)
 &=\inf_{c\in\mathbb C}\int|f-c|^{2}h\,\dd\mu \\
 &\le h_+\inf_{c\in\mathbb C}\int|f-c|^{2}\dd\mu
 =h_+\operatorname{Var}_{\mu}(f).
 \label{eq:appE-variance-density-comparison}
\end{align}
Since $\lambda>0$, we can multiply \eqref{eq:appE-form-density-comparison}
by $h_+/\lambda$ and use \eqref{eq:appE-reference-Poincare} to obtain
\eqref{eq:appE-perturbed-Poincare} on $\mathcal C$.
Convergence in the $\mathcal E_\nu$ form norm implies convergence in $L^2(\nu)$
and convergence of the energies by \eqref{eq:appE-form-norm}.
Variance is continuous in $L^2(\nu)$, so the inequality extends to the entire
form domain.

For the Gibbs density take $h_-\equiv e^{-\sup W}/Z$ and
$h_+\equiv e^{-\inf W}/Z$. Integrating the common nonnegative density
gives \eqref{eq:appE-form-density-comparison} on $\mathcal C$ with this
choice of $h_-$. Thus we may use
\begin{equation}
 \frac{h_+}{h_-}
 = e^{\sup W-\inf W}
 =e^{\operatorname{osc}W},
 \label{eq:appE-density-oscillation}
\end{equation}
which gives \eqref{eq:appE-Holley-Stroock-Poincare}.
\end{proof}
Let $(X,\mathcal F,\mu)$ be a probability space and let $\mathcal G\subset\mathcal F$ be a sub-$\sigma$-algebra.  Conditional expectation is the orthogonal projection of $L^{2}(\mu)$ onto $L^{2}(\mathcal G)$.

\begin{lemma}[Law of total variance]
\label{lem:appE-total-variance}
For every $f\in L^{2}(\mu)$,
\begin{equation}
 \operatorname{Var}_{\mu}(f)
 =\mathbb E_{\mu}\!\left[\operatorname{Var}(f\mid\mathcal G)\right]
 +\operatorname{Var}_{\mu}\!\left(\mathbb E[f\mid\mathcal G]\right).
 \label{eq:total-variance}
\end{equation}
\end{lemma}

\begin{proof}
Write
\begin{equation}
 f-\mathbb E f
 =\bigl(f-\mathbb E[f\mid\mathcal G]\bigr)
 +\bigl(\mathbb E[f\mid\mathcal G]-\mathbb E f\bigr).
 \label{eq:appE-variance-orthogonal-decomposition}
\end{equation}
The first term is orthogonal to every $\mathcal G$-measurable square-integrable function, and the second term is $\mathcal G$-measurable.  Taking squared norms proves \eqref{eq:total-variance}.
\end{proof}

The next theorem gives an abstract two-level gluing principle.  It is the precise form of the heuristic assertion that a global gap follows from conditional gaps and a gap for the coarse variables, provided the global energy controls both the conditional and coarse energies.  Decomposition methods of this type are developed in \cite{r77,r78}.

\begin{theorem}[Conditional-variance gluing]
\label{thm:appE-conditional-gluing}
Let $\xi:X\to Y$ be measurable, let $\bar\mu=\xi_{\#}\mu$, and let
\begin{equation}
 \mu(\dd x)=\int_Y\mu_y(\dd x)\,\bar\mu(\dd y)
 \label{eq:appE-disintegration}
\end{equation}
be a disintegration, so that $\mu_y$ is supported on $\xi^{-1}(\{y\})$ for $\bar\mu$-almost every $y$.  Let $\mathcal E$ be a nonnegative quadratic form on $L^{2}(\mu)$.  For almost every $y$, let $\mathcal E_y$ be a nonnegative form on $L^{2}(\mu_y)$, and let $\overline{\mathcal E}$ be a nonnegative form on $L^{2}(\bar\mu)$.  Suppose there are constants $c_{\mathrm f},c_{\mathrm c}\ge0$ and $\lambda_{\mathrm f},\lambda_{\mathrm c}>0$ such that
\begin{equation}
 \operatorname{Var}_{\mu_y}(g)
 \le\lambda_{\mathrm f}^{-1}\mathcal E_y(g,g)
 \label{eq:appE-fiber-Poincare}
\end{equation}
for almost every $y$,
\begin{equation}
 \int_Y\mathcal E_y(f,f)\,\bar\mu(\dd y)
 \le c_{\mathrm f}\mathcal E(f,f),
 \label{eq:appE-fiber-energy-control}
\end{equation}
\begin{equation}
 \operatorname{Var}_{\bar\mu}(h)
 \le\lambda_{\mathrm c}^{-1}\overline{\mathcal E}(h,h),
 \label{eq:appE-coarse-Poincare}
\end{equation}
and
\begin{equation}
 \overline{\mathcal E}(Mf,Mf)
 \le c_{\mathrm c}\mathcal E(f,f),
 \qquad
 Mf(y)=\int f\,\dd\mu_y.
 \label{eq:appE-coarse-energy-control}
\end{equation}
Then
\begin{equation}
 \operatorname{Var}_{\mu}(f)
 \le
 \left(
 \frac{c_{\mathrm f}}{\lambda_{\mathrm f}}
 +\frac{c_{\mathrm c}}{\lambda_{\mathrm c}}
 \right)\mathcal E(f,f).
 \label{eq:appE-global-gluing-Poincare}
\end{equation}
\end{theorem}

\begin{proof}
Apply Lemma~\ref{lem:appE-total-variance} to the sub-$\sigma$-algebra generated by $\xi$.  The conditional term satisfies
\begin{align}
 \int_Y\operatorname{Var}_{\mu_y}(f)\,\bar\mu(\dd y)
 &\le\lambda_{\mathrm f}^{-1}
 \int_Y\mathcal E_y(f,f)\,\bar\mu(\dd y) \\
 &\le\frac{c_{\mathrm f}}{\lambda_{\mathrm f}}
 \mathcal E(f,f).
 \label{eq:appE-fiber-gluing-proof}
\end{align}
The variance of the conditional mean satisfies
\begin{align}
 \operatorname{Var}_{\bar\mu}(Mf)
 &\le\lambda_{\mathrm c}^{-1}
 \overline{\mathcal E}(Mf,Mf) \\
 &\le\frac{c_{\mathrm c}}{\lambda_{\mathrm c}}
 \mathcal E(f,f).
 \label{eq:appE-coarse-gluing-proof}
\end{align}
Adding the two estimates and using \eqref{eq:total-variance} proves \eqref{eq:appE-global-gluing-Poincare}.
\end{proof}

\begin{corollary}[Finite-partition gluing]
\label{cor:appE-finite-partition-gluing}
For real or complex $f\in L^2(\mu)$ in the common form domain, let
\begin{equation}
 X=\bigsqcup_{i=1}^{N}X_i,
 \qquad
 p_i=\mu(X_i)>0,
 \qquad
 \mu_i=\mu(\,\cdot\mid X_i).
 \label{eq:appE-finite-partition}
\end{equation}
Fix finite positive real numbers $\lambda_{\mathrm f},\lambda_{\mathrm c}$.
Suppose $\mathcal E$ is a nonnegative form and $\mathcal E_i$ are local forms satisfying
\begin{equation}
 \sum_{i=1}^{N}p_i\mathcal E_i(f,f)
 \le c_{\mathrm f}\mathcal E(f,f),
 \qquad
 \operatorname{Var}_{\mu_i}(f)
 \le\lambda_{\mathrm f}^{-1}\mathcal E_i(f,f),
 \label{eq:appE-local-partition-gaps}
\end{equation}
and $\overline P$ is a reversible Markov kernel on $\{1,\ldots,N\}$
with invariant distribution $p=(p_i)$. Assume for every coarse test
$h$ that
\begin{equation}
 \lambda_{\mathrm c}\operatorname{Var}_p(h)
 \le \tfrac12\sum_{i,j}p_i\overline P(i,j)|h_i-h_j|^2 .
\end{equation}
If
\begin{equation}
 \frac12\sum_{i,j=1}^{N}
 p_i\overline P(i,j)
 \bigl|\mu_i(f)-\mu_j(f)\bigr|^{2}
 \le c_{\mathrm c}\mathcal E(f,f),
 \label{eq:appE-bridge-control}
\end{equation}
then
\begin{equation}
 \operatorname{Var}_{\mu}(f)
 \le
 \left(
 \frac{c_{\mathrm f}}{\lambda_{\mathrm f}}
 +\frac{c_{\mathrm c}}{\lambda_{\mathrm c}}
 \right)\mathcal E(f,f).
 \label{eq:appE-finite-partition-global-gap}
\end{equation}
\end{corollary}

\begin{proof}
Apply Theorem~\ref{thm:appE-conditional-gluing} with $Y=\{1,\ldots,N\}$, $\bar\mu(i)=p_i$, and
\begin{equation}
 \overline{\mathcal E}(h,h)
 =\frac12\sum_{i,j}p_i\overline P(i,j)|h_i-h_j|^2.
 \label{eq:appE-coarse-chain-form}
\end{equation}
The conditional mean is $Mf(i)=\mu_i(f)$, and \eqref{eq:appE-bridge-control} is precisely \eqref{eq:appE-coarse-energy-control}.
\end{proof} 
Let $P$ be a reversible Markov kernel on $(X,\mathcal F,\pi)$ and let
\begin{equation}
 Q(\dd x,\dd y)=\pi(\dd x)P(x,\dd y)
 \label{eq:appE-edge-measure-Q}
\end{equation}
be its symmetric edge measure.  For measurable $A,B\subset X$, write
\begin{equation}
 Q(A,B)=\int_A P(x,B)\pi(\dd x).
 \label{eq:appE-edge-flow}
\end{equation}

\begin{definition}[Conductance]
\label{def:appE-conductance}
The conductance of $P$ is
\begin{equation}
 \operatorname{Cond}(P)
 =\inf_{0<\pi(A)\le1/2}
 \frac{Q(A,A^{c})}{\pi(A)}.
 \label{eq:conductance-app}
\end{equation}
Here and in \eqref{eq:appE-Poincare-constant} we use the extended infimum $+\infty$ for an empty test family.  The variational formula for $\lambda(P)$ also applies to reducible reversible kernels.
\end{definition}

\begin{lemma}[Layer-cake and coarea identities]
\label{lem:appE-layer-cake-coarea}
If $h:X\to[0,\infty)$ is measurable and integrable, then
\begin{equation}
 \int_X h\,\dd\pi
 =\int_{0}^{\infty}\pi(\{h>t\})\,\dd t.
 \label{eq:appE-layer-cake}
\end{equation}
If, in addition, $Q$ is symmetric and $h$ is integrable with respect to both marginals of $Q$, then
\begin{equation}
 \int_{X\times X}|h(x)-h(y)|\,Q(\dd x,\dd y)
 =2\int_{0}^{\infty}
 Q(\{h>t\},\{h\le t\})\,\dd t.
 \label{eq:appE-coarea}
\end{equation}
\end{lemma}

\begin{proof}
For every $s\ge0$,
\begin{equation}
 s=\int_{0}^{\infty}1_{\{s>t\}}\,\dd t.
 \label{eq:appE-scalar-layer-cake}
\end{equation}
Tonelli's theorem applied to $s=h(x)$ gives \eqref{eq:appE-layer-cake}.  Likewise,
\begin{equation}
 |h(x)-h(y)|
 =\int_{0}^{\infty}
 \left|1_{\{h(x)>t\}}-1_{\{h(y)>t\}}\right|\,\dd t.
 \label{eq:appE-scalar-coarea}
\end{equation}
After integrating against $Q$ and applying Tonelli, the integrand is
\begin{equation}
 Q(\{h>t\},\{h\le t\})
 +Q(\{h\le t\},\{h>t\}).
 \label{eq:appE-coarea-two-directions}
\end{equation}
Symmetry of $Q$ makes the two terms equal and proves \eqref{eq:appE-coarea}.
\end{proof}

\begin{theorem}[Cheeger inequality for reversible Markov kernels]
\label{thm:appE-Cheeger-Markov}
Let $P$ be a reversible Markov kernel with conductance $c_P=\operatorname{Cond}(P)$ and Poincar\'e constant $\lambda(P)$.  Then
\begin{equation}
 \frac{c_P^{2}}{2}
 \le\lambda(P)\le2c_P.
 \label{eq:appE-Cheeger-two-sided}
\end{equation}
\end{theorem}

\begin{proof}
If there is no admissible cut, every measurable set has probability zero or one.  Rational sublevel sets then show that every $L^2(\pi)$ function is almost surely constant, so both infima are $+\infty$.  Otherwise the upper bound below applies also when $c_P=0$, in which case the lower bound follows by nonnegativity.  To prove the lower bound take $c_P>0$.  Let $g\ge0$ belong to $L^2(\pi)$ with $\pi(g>0)\le1/2$.  Put $h=g^{2}$.  Every superlevel set $\{h>t\}$ has measure at most $1/2$.  Lemma~\ref{lem:appE-layer-cake-coarea} and the definition of conductance give
\begin{align}
 \int|g(x)^{2}-g(y)^{2}|\,\dd Q
 &=2\int_{0}^{\infty}Q(\{h>t\},\{h\le t\})\,\dd t \\
 &\ge2c_P\int_{0}^{\infty}\pi(\{h>t\})\,\dd t
 =2c_P\|g\|_{L^{2}(\pi)}^{2}.
 \label{eq:appE-Cheeger-coarea-lower}
\end{align}
On the other hand, Cauchy-Schwarz gives
\begin{align}
 \int|g(x)^{2}-g(y)^{2}|\,\dd Q
 &\le
 \left(\int|g(x)-g(y)|^{2}\dd Q\right)^{1/2}
 \left(\int|g(x)+g(y)|^{2}\dd Q\right)^{1/2}.
 \label{eq:appE-Cheeger-Cauchy}
\end{align}
The first factor is $(2\mathcal E_P(g,g))^{1/2}$.  Since both marginals of $Q$ equal $\pi$,
\begin{equation}
 \int|g(x)+g(y)|^{2}\dd Q
 \le2\int\bigl(g(x)^{2}+g(y)^{2}\bigr)\dd Q
 =4\|g\|_{2}^{2}.
 \label{eq:appE-Cheeger-second-factor}
\end{equation}
Combining \eqref{eq:appE-Cheeger-coarea-lower}-\eqref{eq:appE-Cheeger-second-factor} yields
\begin{equation}
 \|g\|_{2}^{2}
 \le\frac{2}{c_P^{2}}\mathcal E_P(g,g).
 \label{eq:appE-one-sided-Cheeger}
\end{equation}

For real-valued $f\in L^{2}(\pi)$, choose a median $\operatorname{med}(f)$, so that
\begin{equation}
 \pi(f>\operatorname{med}(f))\le\frac12,
 \qquad
 \pi(f<\operatorname{med}(f))\le\frac12.
 \label{eq:appE-median}
\end{equation}
Define $f_{+}=(f-\operatorname{med}(f))_{+}$ and $f_{-}=(\operatorname{med}(f)-f)_{+}$.  Both functions satisfy the support hypothesis of \eqref{eq:appE-one-sided-Cheeger}.  Pointwise,
\begin{equation}
 |f_{+}(x)-f_{+}(y)|^{2}
 +|f_{-}(x)-f_{-}(y)|^{2}
 \le|f(x)-f(y)|^{2},
 \label{eq:appE-positive-negative-contraction}
\end{equation}
so
\begin{equation}
 \mathcal E_P(f_{+},f_{+})
 +\mathcal E_P(f_{-},f_{-})
 \le\mathcal E_P(f,f).
 \label{eq:appE-positive-negative-energy}
\end{equation}
The variational characterization of variance and \eqref{eq:appE-one-sided-Cheeger} give
\begin{align}
 \operatorname{Var}_{\pi}(f)
 &\le\int|f-\operatorname{med}(f)|^{2}\dd\pi
 =\|f_{+}\|_{2}^{2}+\|f_{-}\|_{2}^{2} \\
 &\le\frac{2}{c_P^{2}}
 \bigl(\mathcal E_P(f_{+},f_{+})+\mathcal E_P(f_{-},f_{-})\bigr)
 \le\frac{2}{c_P^{2}}\mathcal E_P(f,f).
 \label{eq:appE-Cheeger-lower-proof}
\end{align}
Thus $\lambda(P)\ge c_P^{2}/2$.

For the upper bound, choose $A$ with $0<\pi(A)\le1/2$.  Then
\begin{equation}
 \mathcal E_P(1_A,1_A)=Q(A,A^{c}),
 \qquad
 \operatorname{Var}_{\pi}(1_A)
 =\pi(A)(1-\pi(A))\ge\frac12\pi(A).
 \label{eq:appE-indicator-Rayleigh}
\end{equation}
Therefore
\begin{equation}
 \lambda(P)
 \le\frac{\mathcal E_P(1_A,1_A)}
 {\operatorname{Var}_{\pi}(1_A)}
 \le2\frac{Q(A,A^{c})}{\pi(A)}.
 \label{eq:appE-Cheeger-upper-proof}
\end{equation}
Taking the infimum over $A$ proves $\lambda(P)\le2c_P$.  The argument was written for real-valued functions.  For complex $f$, apply the real inequality to $\operatorname{Re}f$ and $\operatorname{Im}f$ and use
\begin{equation}
 \operatorname{Var}_{\pi}(f)
 =\operatorname{Var}_{\pi}(\operatorname{Re}f)
 +\operatorname{Var}_{\pi}(\operatorname{Im}f),
 \qquad
 \mathcal E_P(f,f)
 =\mathcal E_P(\operatorname{Re}f,\operatorname{Re}f)
 +\mathcal E_P(\operatorname{Im}f,\operatorname{Im}f).
 \label{eq:appE-complex-Cheeger-reduction}
\end{equation}
\end{proof}

The constants in \eqref{eq:appE-Cheeger-two-sided} agree with the standard reversible-kernel normalization used in \cite{r79}.  For continuous-time jump forms, the total jump rate enters the lower bound.

\begin{corollary}[Cheeger inequality for bounded-rate jump forms]
\label{cor:appE-Cheeger-jump}
Let $J(\dd x,\dd y)$ be a symmetric measure on $X\times X\setminus\{x=y\}$ admitting the disintegration
\begin{equation}
 J(\dd x,\dd y)=\pi(\dd x)j(x,\dd y),
 \label{eq:appE-jump-disintegration}
\end{equation}
where
\begin{equation}
 j(x,X)\le M
 \quad\text{for }\pi\text{-almost every }x
 \label{eq:appE-bounded-jump-rate}
\end{equation}
with $0\le M<\infty$, where $\pi$ is a probability measure.  Define
\begin{equation}
 \mathcal E_J(f,f)
 =\frac12\int|f(x)-f(y)|^{2}J(\dd x,\dd y)
 \label{eq:appE-continuous-jump-form}
\end{equation}
and
\begin{equation}
 \Phi_J
 =\inf_{0<\pi(A)\le1/2}
 \frac{J(A,A^{c})}{\pi(A)}.
 \label{eq:appE-jump-conductance}
\end{equation}
Use the value $+\infty$ for an infimum over the empty set, both for $\Phi_J$ and for the Poincar\'e constant $\lambda_J$ of $\mathcal E_J$.  If $M>0$, then
\begin{equation}
 \frac{\Phi_J^{2}}{2M}
 \le\lambda_J\le2\Phi_J.
 \label{eq:appE-jump-Cheeger-two-sided}
\end{equation}
If $M=0$, then $J=0$.  In this case both constants vanish when an admissible cut exists, and both equal $+\infty$ otherwise.
\end{corollary}

\begin{proof}
In the absence of an admissible cut, every measurable set has probability zero or one.  Applying this observation to the rational sublevel sets of the real and imaginary parts of $f$ shows that every $L^2(\pi)$ function is constant almost everywhere.  Both infima are then empty.  Otherwise, an admissible indicator has positive variance.  If $M=0$, integration of the rate gives $J(X\times X)=0$, and both infima vanish.  Take $M>0$ and assume that an admissible cut exists.  The coarea lower bound is unchanged.  In the Cauchy-Schwarz estimate, the second factor satisfies
\begin{align}
 \int|g(x)+g(y)|^{2}\dd J
 &\le2\int(g(x)^{2}+g(y)^{2})\dd J \\
 &=4\int g(x)^{2}j(x,X)\pi(\dd x)
 \le4M\|g\|_{2}^{2}.
 \label{eq:appE-jump-second-factor}
\end{align}
Repeating the proof of Theorem~\ref{thm:appE-Cheeger-Markov} gives
\begin{equation}
 \Phi_J^{2}\operatorname{Var}_{\pi}(f)
 \le 2M\mathcal E_J(f,f).
 \label{eq:appE-jump-Cheeger-lower}
\end{equation}
Here one keeps $\Phi_J^2$ on the left, including when $\Phi_J=0$.  For a complex function one adds the inequalities for its real and imaginary parts.  Testing an admissible indicator yields the upper bound.
\end{proof}

\begin{corollary}[Bottleneck obstruction]
\label{cor:appE-bottleneck-obstruction}
If a sequence of reversible Markov kernels $P_n$ admits measurable sets $A_n$ with
\begin{equation}
 0<\pi_n(A_n)\le\frac12,
 \qquad
 \frac{Q_n(A_n,A_n^{c})}{\pi_n(A_n)}\longrightarrow0,
 \label{eq:appE-vanishing-bottleneck}
\end{equation}
then their Poincar\'e constants satisfy $\lambda(P_n)\to0$.
\end{corollary}

\begin{proof}
The upper Cheeger bound in \eqref{eq:appE-Cheeger-two-sided} gives
\begin{equation}
 \lambda(P_n)
 \le2\frac{Q_n(A_n,A_n^{c})}{\pi_n(A_n)},
 \label{eq:appE-bottleneck-proof}
\end{equation}
which tends to zero.
\end{proof} 
The IMS formula separates local coercivity from localization errors.  For strongly local Dirichlet forms the error is measured by the carr\'e du champ of the partition functions; for jump forms it is measured by their oscillation across the jump kernel.  The classical differential-operator version is described in \cite{r80}.

\Dtopic{technical.62}{Localization of diffusion and jump forms}
\begin{definition}[Carr\'e-du-champ form]
\label{def:appE-carre-du-champ}
A closed symmetric form $(\mathcal E,\mathcal D(\mathcal E))$ on $L^{2}(\mu)$ is said to possess a carr\'e du champ on an algebraic core $\mathcal C\subset\mathcal D(\mathcal E)\cap L^{\infty}(\mu)$ if there is a symmetric bilinear map
\begin{equation}
 \Gamma:\mathcal C\times\mathcal C\to L^{1}(\mu)
 \label{eq:appE-Gamma-map}
\end{equation}
such that
\begin{equation}
 \mathcal E(f,g)=\int\Gamma(f,g)\dd\mu,
 \label{eq:appE-energy-Gamma}
\end{equation}
\begin{equation}
 \Gamma(fg,h)=f\Gamma(g,h)+g\Gamma(f,h),
 \label{eq:appE-Gamma-Leibniz}
\end{equation}
and $\Gamma(f,f)\ge0$ almost everywhere.
\end{definition}

\begin{proposition}[IMS identity for carr\'e-du-champ forms]
\label{prop:ims-app}
Let $\chi_1,\ldots,\chi_N\in\mathcal C$ be real-valued and satisfy
\begin{equation}
 \sum_{j=1}^{N}\chi_j^{2}=1
 \quad\mu\text{-almost everywhere}.
 \label{eq:appE-partition-unity}
\end{equation}
Then, for every real-valued $f\in\mathcal C$,
\begin{equation}
 \sum_{j=1}^{N}\mathcal E(\chi_jf,\chi_jf)
 =\mathcal E(f,f)
 +\int f^{2}\sum_{j=1}^{N}\Gamma(\chi_j,\chi_j)\dd\mu.
 \label{eq:ims-app}
\end{equation}
\end{proposition}

\begin{proof}
The Leibniz rule and symmetry of $\Gamma$ give
\begin{align}
 \Gamma(\chi_jf,\chi_jf)
 &=\chi_j^{2}\Gamma(f,f)
 +f^{2}\Gamma(\chi_j,\chi_j)
 +2\chi_jf\Gamma(\chi_j,f).
 \label{eq:appE-IMS-Gamma-expansion}
\end{align}
Summing over $j$, the first term becomes $\Gamma(f,f)$ by \eqref{eq:appE-partition-unity}.  For the cross term, the Leibniz rule gives
\begin{equation}
 \sum_{j=1}^{N}2\chi_j\Gamma(\chi_j,f)
 =\Gamma\left(\sum_{j=1}^{N}\chi_j^{2},f\right)
 =\Gamma(1,f)=0.
 \label{eq:appE-IMS-cross-cancellation}
\end{equation}
Integrating the resulting identity proves \eqref{eq:ims-app}.
\end{proof}

\begin{theorem}[IMS identity for symmetric jump forms]
\label{thm:appE-jump-IMS}
Let $J$ be a symmetric measure and let $\mathcal E_J$ be given by \eqref{eq:appE-continuous-jump-form}.  Let $\chi_1,\ldots,\chi_N$ be bounded real-valued measurable functions satisfying \eqref{eq:appE-partition-unity} with $\mu$ equal to the first marginal of $J$.  Then, for every real-valued measurable $f$ with finite energy and finite localized energies,
\begin{align}
 \sum_{j=1}^{N}\mathcal E_J(\chi_jf,\chi_jf)
 &=\mathcal E_J(f,f) \\
 &\quad+\frac12\int f(x)f(y)
 \sum_{j=1}^{N}(\chi_j(x)-\chi_j(y))^{2}
 J(\dd x,\dd y).
 \label{eq:appE-jump-IMS-identity}
\end{align}
If $J=\pi(\dd x)j(x,\dd y)$ is a disintegration and we put
\begin{equation}
 W_{\chi}(x)
 =\int\sum_{j=1}^{N}(\chi_j(x)-\chi_j(y))^{2}
 j(x,\dd y),
 \label{eq:appE-jump-localization-potential}
\end{equation}
then, with the nonnegative integral convention $0\cdot\infty=0$,
\begin{equation}
 \left|
 \sum_{j=1}^{N}\mathcal E_J(\chi_jf,\chi_jf)
 -\mathcal E_J(f,f)
 \right|
 \le\frac12\int f^{2}W_{\chi}\dd\pi.
 \label{eq:appE-jump-IMS-bound}
\end{equation}
\end{theorem}

\begin{proof}
By symmetry the partition holds at both endpoints for $J$-almost every $(x,y)$.  For each such pair,
\begin{align}
 \sum_j|\chi_j(x)f(x)-\chi_j(y)f(y)|^{2}
 &=|f(x)|^{2}+|f(y)|^{2}
 -2\operatorname{Re}\bigl(\overline{f(x)}f(y)\bigr)
 \sum_j\chi_j(x)\chi_j(y).
 \label{eq:appE-jump-IMS-first-expansion}
\end{align}
Because
\begin{equation}
 \sum_j(\chi_j(x)-\chi_j(y))^{2}
 =2-2\sum_j\chi_j(x)\chi_j(y),
 \label{eq:appE-partition-difference-identity}
\end{equation}
one obtains
\begin{align}
 \sum_j|\chi_j(x)f(x)-\chi_j(y)f(y)|^{2}
 &=|f(x)-f(y)|^{2} \\
 &\quad+\operatorname{Re}\bigl(\overline{f(x)}f(y)\bigr)
 \sum_j(\chi_j(x)-\chi_j(y))^{2}.
 \label{eq:appE-jump-IMS-pointwise}
\end{align}
The signed term on the right is integrable, being the difference of two integrable quantities.  Write $V(x,y)\equiv\sum_j(\chi_j(x)-\chi_j(y))^2$.  Since $V\le4$ on these pairs,
\begin{equation}
 f(x)^2 V(x,y)
 \le 4(f(x)-f(y))^2+2|f(x)f(y)|V(x,y).
\end{equation}
Thus the square majorant is integrable as well.  Integrating \eqref{eq:appE-jump-IMS-pointwise} against $J/2$ proves \eqref{eq:appE-jump-IMS-identity}.  The elementary inequality
\begin{equation}
 |\overline{f(x)}f(y)|
 \le\frac12\bigl(|f(x)|^{2}+|f(y)|^{2}\bigr)
 \label{eq:appE-product-square-bound}
\end{equation}
and symmetry of $J$ imply
\begin{align}
 \left|\text{error term}\right|
 &\le\frac14\int
 \bigl(|f(x)|^{2}+|f(y)|^{2}\bigr)
 \sum_j(\chi_j(x)-\chi_j(y))^{2}\dd J \\
 &=\frac12\int |f(x)|^{2}W_{\chi}(x)\pi(\dd x),
 \label{eq:appE-jump-IMS-error-proof}
\end{align}
which is \eqref{eq:appE-jump-IMS-bound}.
\end{proof}

The next theorem isolates the abstract argument by which local gaps and coarse-mode control yield a global gap.  It applies equally to the local and jump IMS formulas once their localization errors have been bounded.

\begin{theorem}[Abstract IMS gluing]
\label{thm:appE-abstract-IMS-gluing}
Let $(\mathcal E,\mathcal D(\mathcal E))$ be a closed nonnegative form on $\mathcal H$, let $\Omega\in\mathcal H$ be normalized, and let $\chi_1,\ldots,\chi_N$ be bounded operators preserving the form domain and satisfying
\begin{equation}
 \sum_{j=1}^{N}\|\chi_jf\|^{2}=\|f\|^{2}.
 \label{eq:appE-abstract-partition-norm}
\end{equation}
Assume there are constants $r\ge0$, $\lambda_{\mathrm{loc}}>r$, and $C_{\mathrm c}\ge0$, together with linear functionals $\ell_j$ on the form domain, such that
\begin{equation}
 \mathcal E(f,f)
 \ge\sum_{j=1}^{N}\mathcal E(\chi_jf,\chi_jf)
 -r\|f\|^{2},
 \label{eq:appE-abstract-IMS-lower}
\end{equation}
\begin{equation}
 \mathcal E(\chi_jf,\chi_jf)
 \ge\lambda_{\mathrm{loc}}
 \bigl(\|\chi_jf\|^{2}-|\ell_j(f)|^{2}\bigr),
 \label{eq:appE-abstract-local-gap}
\end{equation}
and
\begin{equation}
 \sum_{j=1}^{N}|\ell_j(f)|^{2}
 \le C_{\mathrm c}\mathcal E(f,f)
 \qquad
 (f\perp\Omega).
 \label{eq:appE-coarse-mode-control}
\end{equation}
Then
\begin{equation}
 \mathcal E(f,f)
 \ge
 \frac{\lambda_{\mathrm{loc}}-r}
 {1+\lambda_{\mathrm{loc}}C_{\mathrm c}}
 \|f\|^{2}
 \qquad
 (f\perp\Omega).
 \label{eq:appE-IMS-global-gap}
\end{equation}
\end{theorem}

\begin{proof}
Summing \eqref{eq:appE-abstract-local-gap} and using \eqref{eq:appE-abstract-partition-norm} gives
\begin{equation}
 \sum_j\mathcal E(\chi_jf,\chi_jf)
 \ge\lambda_{\mathrm{loc}}
 \left(\|f\|^{2}-\sum_j|\ell_j(f)|^{2}\right).
 \label{eq:appE-summed-local-gap}
\end{equation}
Insert this into \eqref{eq:appE-abstract-IMS-lower}.  For $f\perp\Omega$, use \eqref{eq:appE-coarse-mode-control} to obtain
\begin{align}
 \mathcal E(f,f)
 &\ge(\lambda_{\mathrm{loc}}-r)\|f\|^{2}
 -\lambda_{\mathrm{loc}}C_{\mathrm c}\mathcal E(f,f).
 \label{eq:appE-IMS-absorption}
\end{align}
Moving the last term to the left and dividing by $1+\lambda_{\mathrm{loc}}C_{\mathrm c}$ proves \eqref{eq:appE-IMS-global-gap}.
\end{proof}

\begin{corollary}[Localization-error constants]
\label{cor:appE-localization-error-constants}
In the setting of Proposition~\ref{prop:ims-app}, assume that $\sum_j\Gamma(\chi_j,\chi_j)$ is essentially bounded.  Then \eqref{eq:appE-abstract-IMS-lower} holds on the real form domain with
\begin{equation}
 r=
 \left\|\sum_{j=1}^{N}\Gamma(\chi_j,\chi_j)\right\|_{L^{\infty}(\mu)}.
 \label{eq:appE-local-IMS-r}
\end{equation}
In the disintegrated setting of Theorem~\ref{thm:appE-jump-IMS}, take the partition relative to $\pi$ and suppose that $W_\chi$ is essentially bounded with respect to $\pi$.  Then the same inequality holds for every real $f\in L^2(\pi)$ of finite jump energy with
\begin{equation}
 r=\frac12\|W_{\chi}\|_{L^{\infty}(\pi)}.
 \label{eq:appE-jump-IMS-r}
\end{equation}
\end{corollary}

\begin{proof}
For the local form, rearranging \eqref{eq:ims-app} gives
\begin{equation}
 \mathcal E(f,f)
 =\sum_j\mathcal E(\chi_jf,\chi_jf)
 -\int f^{2}\sum_j\Gamma(\chi_j,\chi_j)\dd\mu,
 \label{eq:appE-local-IMS-rearranged}
\end{equation}
and the last integral is at most $r\|f\|^{2}$.  In the shifted form norm $\|f\|_{\mathcal E}^{2}\equiv\|f\|_2^2+\mathcal E(f,f)$, each term satisfies
\begin{equation}
 \|\chi_j f\|_{\mathcal E}^{2}\le(1+r)\|f\|_{\mathcal E}^{2}.
\end{equation}
This follows from the estimate on the core, nonnegativity of the energies and $|\chi_j|\le1$ almost everywhere.  Approximation in the form norm therefore gives limits of the localized vectors in the closed domain.  Their $L^2$ limits are the products $\chi_j f$, so the inequality passes to the full domain.
For the jump form, the first marginal is absolutely continuous with respect to $\pi$.  Disintegration gives
\begin{equation}
 \int f(x)^2 V(x,y)\,J(\dd x,\dd y)
 \le\|W_\chi\|_{L^\infty(\pi)}\|f\|_2^2
\end{equation}
with $V$ as in the proof of Theorem~\ref{thm:appE-jump-IMS}.  By symmetry the same estimate holds with $x$ and $y$ interchanged.  The cross term in \eqref{eq:appE-jump-IMS-pointwise} is therefore integrable.  The pointwise identity now gives finiteness of all localized energies, and \eqref{eq:appE-jump-IMS-bound} yields \eqref{eq:appE-jump-IMS-r}.
\end{proof} 
Let $\mathcal H=\mathcal H_P\oplus\mathcal H_Q$.  Let $A$ and $D$ be self-adjoint operators on $\mathcal H_P$ and $\mathcal H_Q$, respectively, and let $B:\mathcal H_Q\to\mathcal H_P$ be bounded.  The block operator
\begin{equation}
 H=
 \begin{pmatrix}
 A&B\\
 B^{*}&D
 \end{pmatrix}
 \label{eq:block-operator-app}
\end{equation}
is self-adjoint on $\mathcal D(A)\oplus\mathcal D(D)$ by the bounded perturbation theorem \cite{Kato1995}.  The algebraic reduction below is the projection version of the Feshbach-Schur method; smooth variants used in operator-theoretic renormalization are developed in \cite{r81}.

\Dtopic{technical.63}{Low- and high-energy sector estimates}
\begin{theorem}[Feshbach-Schur factorization]
\label{thm:feshbach-app}
Let $z\in\rho(D)$ and set
\begin{equation}
 R_D(z)=(D-z)^{-1}.
 \label{eq:appE-D-resolvent}
\end{equation}
Define the Feshbach operator on $\mathcal D(A)$ by
\begin{equation}
 F_P(z)=A-z-BR_D(z)B^{*}.
 \label{eq:feshbach-app}
\end{equation}
Then
\begin{equation}
 H-z
 =
 \begin{pmatrix}
 I&BR_D(z)\\
 0&I
 \end{pmatrix}
 \begin{pmatrix}
 F_P(z)&0\\
 0&D-z
 \end{pmatrix}
 \begin{pmatrix}
 I&0\\
 R_D(z)B^{*}&I
 \end{pmatrix}
 \label{eq:feshbach-factor-app}
\end{equation}
as an identity on $\mathcal D(A)\oplus\mathcal D(D)$.  Therefore $H-z$ is invertible if and only if $F_P(z)$ is invertible.  The kernel correspondence is
\begin{equation}
 p\in\ker F_P(z)
 \quad\Longleftrightarrow\quad
 \begin{pmatrix}p\\-R_D(z)B^{*}p\end{pmatrix}
 \in\ker(H-z).
 \label{eq:appE-Feshbach-kernel-correspondence}
\end{equation}
If $F_P(z)$ is invertible, then
\begin{equation}
 (H-z)^{-1}
 =
 \begin{pmatrix}
 F_P(z)^{-1}&-F_P(z)^{-1}BR_D(z)\\
 -R_D(z)B^{*}F_P(z)^{-1}
 &R_D(z)+R_D(z)B^{*}F_P(z)^{-1}BR_D(z)
 \end{pmatrix}.
 \label{eq:appE-Feshbach-resolvent}
\end{equation}
\end{theorem}

\begin{proof}
The left triangular factor in \eqref{eq:feshbach-factor-app} is boundedly invertible on $\mathcal H_P\oplus\mathcal H_Q$.  The right triangular factor maps $\mathcal D(A)\oplus\mathcal D(D)$ bijectively onto itself because $R_D(z)B^*p\in\mathcal D(D)$ for every $p\in\mathcal H_P$; its inverse is obtained by changing the sign of the lower-left entry.  Multiplication of the three factors on $\mathcal D(A)\oplus\mathcal D(D)$ gives
\begin{align}
 &\begin{pmatrix}
 I&BR_D(z)\\0&I
 \end{pmatrix}
 \begin{pmatrix}
 F_P(z)&0\\0&D-z
 \end{pmatrix}
 \begin{pmatrix}
 I&0\\R_D(z)B^{*}&I
 \end{pmatrix} \\
 &\qquad=
 \begin{pmatrix}
 F_P(z)+BR_D(z)B^{*}&B\\
 B^{*}&D-z
 \end{pmatrix}
 =
 \begin{pmatrix}
 A-z&B\\B^{*}&D-z
 \end{pmatrix},
 \label{eq:appE-Feshbach-product-verification}
\end{align}
which proves the factorization.  Since $D-z$ is invertible, the diagonal middle factor is invertible exactly when $F_P(z)$ is invertible.  This proves the invertibility equivalence.  Solving the lower block equation
\begin{equation}
 B^{*}p+(D-z)q=0
 \label{eq:appE-Feshbach-lower-equation}
\end{equation}
gives $q=-R_D(z)B^{*}p$, and substitution into the upper equation gives $F_P(z)p=0$, proving \eqref{eq:appE-Feshbach-kernel-correspondence}.  Inverting the three factors in reverse order and multiplying them yields \eqref{eq:appE-Feshbach-resolvent}.
\end{proof}

\begin{theorem}[Two-block coercivity]
\label{thm:appE-two-block-coercivity}
Assume
\begin{equation}
 A\ge\alpha I_{\mathcal H_P},
 \qquad
 D\ge\gamma I_{\mathcal H_Q},
 \qquad
 \|B\|\le\varepsilon,
 \label{eq:appE-two-block-assumptions}
\end{equation}
where $\alpha,\gamma>0$.  Then
\begin{equation}
 H\ge m_{-}I_{\mathcal H},
 \label{eq:appE-two-block-gap}
\end{equation}
with
\begin{equation}
 m_{-}
 =\frac{\alpha+\gamma-
 \sqrt{(\alpha-\gamma)^{2}+4\varepsilon^{2}}}{2}.
 \label{eq:appE-two-block-small-eigenvalue}
\end{equation}
In particular, $m_->0$ when $\varepsilon^{2}<\alpha\gamma$.
\end{theorem}

\begin{proof}
For $(p,q)\in\mathcal D(A)\oplus\mathcal D(D)$,
\begin{align}
 \left\langle
 \begin{pmatrix}p\\q\end{pmatrix},
 H\begin{pmatrix}p\\q\end{pmatrix}
 \right\rangle
 &\ge\alpha\|p\|^{2}+\gamma\|q\|^{2}
 -2\varepsilon\|p\|\|q\|.
 \label{eq:appE-two-block-quadratic-bound}
\end{align}
The right-hand side is the quadratic form of the real symmetric matrix
\begin{equation}
 M=
 \begin{pmatrix}
 \alpha&-\varepsilon\\
 -\varepsilon&\gamma
 \end{pmatrix}
 \label{eq:appE-scalar-block-matrix}
\end{equation}
on the vector $(\|p\|,\|q\|)$.  The eigenvalues of $M$ are
\begin{equation}
 \frac{\alpha+\gamma\pm
 \sqrt{(\alpha-\gamma)^{2}+4\varepsilon^{2}}}{2}.
 \label{eq:appE-scalar-block-eigenvalues}
\end{equation}
Thus the quadratic form is bounded below by $m_-(\|p\|^{2}+\|q\|^{2})$, proving \eqref{eq:appE-two-block-gap}.  The determinant of $M$ is $\alpha\gamma-\varepsilon^{2}$, so its smaller eigenvalue is positive exactly when this determinant is positive.
\end{proof}

\begin{theorem}[Coercivity from the effective Schur complement]
\label{thm:appE-effective-Schur-coercivity}
Assume $D\ge\gamma I$ with $\gamma>0$, and define
\begin{equation}
 F=A-BD^{-1}B^{*}.
 \label{eq:appE-zero-energy-Schur-complement}
\end{equation}
Suppose $F\ge\alpha I$ with $\alpha>0$.  Then
\begin{equation}
 H\ge
 \frac{\min\{\alpha,\gamma\}}
 {(1+\|B\|/\gamma)^{2}}I.
 \label{eq:appE-Schur-coercivity-bound}
\end{equation}
\end{theorem}

\begin{proof}
Since $D^{-1}$ is bounded, the factorization at $z=0$ reads
\begin{equation}
 H=L
 \begin{pmatrix}F&0\\0&D\end{pmatrix}
 L^{*},
 \qquad
 L=
 \begin{pmatrix}I&BD^{-1}\\0&I\end{pmatrix}.
 \label{eq:appE-zero-Feshbach-factorization}
\end{equation}
For $u\in\mathcal D(A)\oplus\mathcal D(D)$,
\begin{align}
 \langle u,Hu\rangle
 &=\left\langle L^{*}u,
 \begin{pmatrix}F&0\\0&D\end{pmatrix}
 L^{*}u\right\rangle \\
 &\ge\min\{\alpha,\gamma\}\|L^{*}u\|^{2}.
 \label{eq:appE-Schur-factor-lower}
\end{align}
The inverse of $L$ is
\begin{equation}
 L^{-1}=
 \begin{pmatrix}I&-BD^{-1}\\0&I\end{pmatrix},
 \label{eq:appE-triangular-inverse}
\end{equation}
and therefore
\begin{equation}
 \|L^{-1}\|
 \le1+\|BD^{-1}\|
 \le1+\frac{\|B\|}{\gamma}.
 \label{eq:appE-triangular-inverse-bound}
\end{equation}
Since $\|u\|\le\|(L^{*})^{-1}\|\,\|L^{*}u\|=\|L^{-1}\|\,\|L^{*}u\|$, equations \eqref{eq:appE-Schur-factor-lower} and \eqref{eq:appE-triangular-inverse-bound} imply \eqref{eq:appE-Schur-coercivity-bound}.
\end{proof}

\begin{corollary}[Vacuum-compatible low/high decomposition]
\label{cor:appE-vacuum-block-coercivity}
Let $\Omega\in\mathcal H_P$ be normalized and suppose
\begin{equation}
 A\Omega=0,
 \qquad
 B^{*}\Omega=0.
 \label{eq:appE-block-vacuum}
\end{equation}
Assume
\begin{equation}
 A\ge\alpha I
 \quad\text{on }\mathcal H_P\ominus\mathbb C\Omega,
 \qquad
 D\ge\gamma I,
 \qquad
 \|B\|\le\varepsilon,
 \label{eq:appE-vacuum-block-bounds}
\end{equation}
with $\varepsilon^{2}<\alpha\gamma$ and at least one of $\alpha,\gamma$ nonnegative.  Then $(\Omega,0)$ spans the kernel of $H$ and
\begin{equation}
 H\ge m_{-}
 \left(I-|\Omega,0\rangle\langle\Omega,0|\right),
 \label{eq:appE-vacuum-block-gap}
\end{equation}
where $m_-$ is given by \eqref{eq:appE-two-block-small-eigenvalue}.
\end{corollary}

\begin{proof}
As $\alpha\gamma>\varepsilon^2\ge0$, both $\alpha$ and $\gamma$ are positive.  Equation \eqref{eq:appE-block-vacuum} gives $H(\Omega,0)=0$.  Every vector $(p,q)$ orthogonal to $(\Omega,0)$ has $p\perp\Omega$, so Theorem~\ref{thm:appE-two-block-coercivity} applies on the vacuum-orthogonal subspace and yields \eqref{eq:appE-vacuum-block-gap}.  Since $m_->0$, no additional vector lies in the kernel.
\end{proof}

The preceding ingredients can be assembled into a single abstract gap theorem.  It expresses the logic of the spectral-geometric reduction without asserting that its hypotheses hold for the four-dimensional gauge theory.

\begin{theorem}[Abstract local-to-global spectral package]
\label{thm:appE-abstract-gap-package}
Let $H\ge0$ be self-adjoint on $\mathcal H=\mathcal H_P\oplus\mathcal H_Q$, and suppose the physical vacuum $\Omega$ lies in $\mathcal H_P$.  Assume that the low-sector quadratic form satisfies the hypotheses of Theorem~\ref{thm:appE-abstract-IMS-gluing}, so that
\begin{equation}
 A\ge\alpha I
 \quad\text{on }\mathcal H_P\ominus\mathbb C\Omega,
 \qquad
 \alpha=
 \frac{\lambda_{\mathrm{loc}}-r}
 {1+\lambda_{\mathrm{loc}}C_{\mathrm c}}>0.
 \label{eq:appE-low-sector-alpha}
\end{equation}
Suppose further that, relative to $\mathcal H_P\oplus\mathcal H_Q$,
\begin{equation}
 H=
 \begin{pmatrix}A&B\\B^{*}&D\end{pmatrix},
 \qquad
 D\ge\gamma I,
 \qquad
 \|B\|\le\varepsilon,
 \qquad
 B^{*}\Omega=0,
 \label{eq:appE-full-gap-package-assumptions}
\end{equation}
where $\gamma>0$ and $\varepsilon^{2}<\alpha\gamma$.  Then
\begin{equation}
 \ker H=\mathbb C(\Omega,0)
 \label{eq:appE-gap-package-kernel}
\end{equation}
and
\begin{equation}
 \operatorname{spec}(H)
 \subset\{0\}\cup[m_{\mathrm{glob}},\infty),
 \label{eq:appE-gap-package-spectrum}
\end{equation}
where
\begin{equation}
 m_{\mathrm{glob}}
 =\frac{\alpha+\gamma-
 \sqrt{(\alpha-\gamma)^{2}+4\varepsilon^{2}}}{2}>0.
 \label{eq:appE-global-gap-constant}
\end{equation}
Consequently,
\begin{equation}
 \|e^{-tH}(I-P_{\Omega})\|
 \le e^{-m_{\mathrm{glob}}t},
 \qquad
 t\ge0,
 \label{eq:appE-global-semigroup-decay}
\end{equation}
where $P_{\Omega}=|\Omega,0\rangle\langle\Omega,0|$.
\end{theorem}

\begin{proof}
Theorem~\ref{thm:appE-abstract-IMS-gluing} gives the low-sector lower bound \eqref{eq:appE-low-sector-alpha}.  Corollary~\ref{cor:appE-vacuum-block-coercivity} then yields the kernel statement and the form inequality
\begin{equation}
 \langle u,Hu\rangle
 \ge m_{\mathrm{glob}}\|(I-P_{\Omega})u\|^{2}
 \label{eq:appE-global-package-form-bound}
\end{equation}
for $u\in\mathcal D(H)$.  By form closure the same inequality holds on $\mathcal D(H^{1/2})$.  Proposition~\ref{prop:rayleigh-app} gives \eqref{eq:appE-gap-package-spectrum}, and Theorem~\ref{thm:appE-gap-equivalences} gives \eqref{eq:appE-global-semigroup-decay}.
\end{proof}

Theorem~\ref{thm:appE-abstract-gap-package} identifies the exact analytic data required for a physical mass-gap estimate: local vacuum-orthogonal coercivity, control of localization-induced coarse modes, a positive separation of the eliminated sector, and a cross-sector coupling below the geometric mean of the two diagonal gaps.  None of these quantities is automatically uniform in the lattice volume, the ultraviolet cutoff, or the depth of a renormalization trajectory.  Uniformity in those parameters is a separate dynamical theorem and cannot be inferred from the abstract form identities proved here.

\section{Generalized Mosco convergence and gap persistence}
\label{app:mosco}
\bookmark[level=1,dest=appendix.U]{Appendix U. Generalized Mosco convergence and gap persistence}
The removal of a cutoff in constructive quantum field theory generally changes the physical Hilbert space.  In a lattice approximation the scalar product is defined by a cutoff-dependent Osterwalder-Schrader form, the null space of that form may vary with the lattice spacing and the volume, and the Hamiltonian acts on the completion of a cutoff-dependent quotient.  It is therefore meaningless to write $H_n\to H$ until a comparison structure has been specified.  The purpose of this appendix is to give a complete functional-analytic framework in which cutoff Hilbert spaces, closed quadratic forms, vacuum projections, resolvents, semigroups, and low-energy spectral subspaces can be compared without placing them artificially in a common $L^2$ space.

The variational convergence used below originates in Mosco's convergence of convex functionals and closed forms \cite{r20,Mosco1994,Attouch1984}.  The formulation for varying Hilbert spaces is modeled on the spectral-structure theory of Kuwae and Shioya \cite{r21}.  The principal result proves that a cutoff-uniform Poincar\'e inequality passes to the limiting form when the forms converge in the generalized Mosco sense and the vacuum vectors are compatible.  The conclusion is a lower bound on the entire limiting vacuum complement and therefore excludes low-energy spectral pollution even when the limiting resolvent is noncompact and the spectrum above the vacuum is continuous.  Compact spectral convergence is treated separately: the sufficient approximation theorems for discrete eigenvalues and spectral multiplicities below use this additional input, whereas persistence of a mass threshold does not.  The gap-transfer assertion is used here as a vacuum-compatible
specialization of variational spectral stability
\cite[Proposition~2.5]{r21}.
Throughout the appendix, Hilbert-space inner products are conjugate-linear in the first argument and linear in the second.  Quadratic forms are written as one-variable functions when no ambiguity can arise, while the corresponding sesquilinear forms are denoted by the same symbol. 
\Dtopic{technical.64}{Weak and strong convergence on varying spaces}
\begin{definition}[Hilbert comparison system]
\label{def:appf-comparison-system}
A Hilbert comparison system is a tuple
\begin{equation}
 \bigl(\mathscr C,\cH,\{\cH_n\}_{n\in\bbN},\Phi,\{\Phi_n\}_{n\in\bbN}\bigr)
 \label{eq:appf-comparison-tuple}
\end{equation}
with the following properties.  The space $\mathscr C$ is a complex vector space, $\cH$ and $\cH_n$ are separable complex Hilbert spaces, and
\begin{equation}
 \Phi:\mathscr C\longrightarrow\cH,
 \qquad
 \Phi_n:\mathscr C\longrightarrow\cH_n
 \label{eq:appf-comparison-maps}
\end{equation}
are linear maps.  The subspace $\Phi(\mathscr C)$ is dense in $\cH$, and for every $F,G\in\mathscr C$ one has
\begin{equation}
 \lim_{n\to\infty}
 \ip{\Phi_nF}{\Phi_nG}_{\cH_n}
 =
 \ip{\Phi F}{\Phi G}_{\cH}.
 \label{eq:appf-core-inner-products}
\end{equation}
No injectivity assumption is imposed on $\Phi$ or on the maps $\Phi_n$.
\end{definition}

If $\Phi F=0$, then \eqref{eq:appf-core-inner-products} gives
\begin{equation}
 \lim_{n\to\infty}\norm{\Phi_nF}_{\cH_n}=0.
 \label{eq:appf-null-identification}
\end{equation}
Thus the comparison system identifies representatives modulo the limiting null space even when the cutoff null spaces are different.  This is the situation arising from cutoff-dependent Osterwalder-Schrader quotients.

\begin{definition}[Weak convergence]
\label{def:appf-weak-convergence}
A sequence $u_n\in\cH_n$ converges weakly to $u\in\cH$, written $u_n\rightharpoonup u$, if
\begin{equation}
 \sup_{n\in\bbN}\norm{u_n}_{\cH_n}<\infty
 \label{eq:appf-weak-boundedness}
\end{equation}
and
\begin{equation}
 \lim_{n\to\infty}
 \ip{u_n}{\Phi_nF}_{\cH_n}
 =
 \ip{u}{\Phi F}_{\cH}
 \label{eq:appf-weak-pairing}
\end{equation}
for every $F\in\mathscr C$.
\end{definition}

\begin{lemma}[Uniqueness of weak limits]
\label{lem:appf-weak-limit-unique}
If a sequence $u_n\in\cH_n$ converges weakly both to $u\in\cH$ and to $v\in\cH$, then $u=v$.
\end{lemma}

\begin{proof}
For every $F\in\mathscr C$, the two weak-convergence relations give
\begin{equation}
 \ip{u-v}{\Phi F}_{\cH}=0.
 \label{eq:appf-weak-limit-orthogonality}
\end{equation}
The density of $\Phi(\mathscr C)$ in $\cH$ implies $u-v=0$.
\end{proof}

\begin{definition}[Strong convergence]
\label{def:appf-strong-convergence}
A sequence $u_n\in\cH_n$ converges strongly to $u\in\cH$, written $u_n\to u$, if there exists a sequence $F_j\in\mathscr C$ such that
\begin{equation}
 \Phi F_j\longrightarrow u
 \quad\text{in }\cH
 \label{eq:appf-core-limit-approximation}
\end{equation}
and
\begin{equation}
 \lim_{j\to\infty}
 \limsup_{n\to\infty}
 \norm{u_n-\Phi_nF_j}_{\cH_n}=0.
 \label{eq:appf-strong-definition}
\end{equation}
\end{definition}

\begin{lemma}[Core vectors converge strongly]
\label{lem:appf-core-strong}
For every $F\in\mathscr C$, the sequence $\Phi_nF$ converges strongly to $\Phi F$.
\end{lemma}

\begin{proof}
Choose the constant approximating sequence $F_j=F$.  Then \eqref{eq:appf-core-limit-approximation} is immediate and
\begin{equation}
 \norm{\Phi_nF-\Phi_nF}_{\cH_n}=0
 \label{eq:appf-core-zero-error}
\end{equation}
for every $n$.
\end{proof}

\begin{lemma}[Weak lower semicontinuity of the norm]
\label{lem:appf-norm-lsc}
If $u_n\rightharpoonup u$, then
\begin{equation}
 \norm{u}_{\cH}
 \le
 \liminf_{n\to\infty}\norm{u_n}_{\cH_n}.
 \label{eq:appf-norm-lsc}
\end{equation}
\end{lemma}

\begin{proof}
Let $L=\liminf_n\norm{u_n}_{\cH_n}$ and pass to a subsequence, without changing notation, for which the norms converge to $L$.  For every $F\in\mathscr C$, the weak convergence, the Cauchy-Schwarz inequality, and \eqref{eq:appf-core-inner-products} give
\begin{align}
 \abs{\ip{u}{\Phi F}_{\cH}}
 &=
 \lim_{n\to\infty}
 \abs{\ip{u_n}{\Phi_nF}_{\cH_n}}
 \notag\\
 &\le
 L\norm{\Phi F}_{\cH}.
 \label{eq:appf-dual-norm-bound}
\end{align}
The density of $\Phi(\mathscr C)$ and the Hilbert-space dual characterization of the norm imply \eqref{eq:appf-norm-lsc}.
\end{proof}

\begin{lemma}[Weak subsequential compactness]
\label{lem:appf-weak-compactness}
Every sequence $u_n\in\cH_n$ satisfying \eqref{eq:appf-weak-boundedness} has a weakly convergent subsequence.
\end{lemma}

\begin{proof}
Choose $F_1,F_2,\ldots\in\mathscr C$ such that the complex linear span of $\{\Phi F_k:k\in\bbN\}$ is dense in $\cH$.  The boundedness of $u_n$ and \eqref{eq:appf-core-inner-products} imply that, for each fixed $k$, the scalar sequence
\begin{equation}
 \ip{u_n}{\Phi_nF_k}_{\cH_n}
 \label{eq:appf-diagonal-scalars}
\end{equation}
 is bounded.  A diagonal extraction gives a subsequence for which \eqref{eq:appf-diagonal-scalars} converges for every $k$.

Let $\mathscr D$ be the algebraic span of the vectors $\Phi F_k$.  For
$w=\sum_{k=1}^{m}c_k\Phi F_k$, define
\begin{equation}
 L(w)=
 \lim_{n\to\infty}
 \ip{u_n}{\sum_{k=1}^{m}c_k\Phi_nF_k}_{\cH_n}.
 \label{eq:appf-limit-functional}
\end{equation}
If $w=0$, then \eqref{eq:appf-core-inner-products} implies
\begin{equation}
 \norm{\sum_{k=1}^{m}c_k\Phi_nF_k}_{\cH_n}\longrightarrow0,
 \label{eq:appf-relation-decay}
\end{equation}
so the right-hand side of \eqref{eq:appf-limit-functional} vanishes.  Hence $L$ is well defined.  If $M=\sup_n\norm{u_n}_{\cH_n}$, then
\begin{equation}
 \abs{L(w)}\le M\norm{w}_{\cH}
 \qquad(w\in\mathscr D).
 \label{eq:appf-functional-bound}
\end{equation}
The functional extends continuously to $\cH$, and the Riesz representation theorem provides $u\in\cH$ such that
\begin{equation}
 L(w)=\ip{u}{w}_{\cH}
 \qquad(w\in\cH).
 \label{eq:appf-riesz-vector}
\end{equation}

For an arbitrary $F\in\mathscr C$, choose $w\in\mathscr D$ satisfying
$\norm{\Phi F-w}_{\cH}<\varepsilon$, and let $w_n$ denote the corresponding linear combination of the vectors $\Phi_nF_k$.  The core inner-product convergence gives
\begin{equation}
 \norm{\Phi_nF-w_n}_{\cH_n}
 \longrightarrow
 \norm{\Phi F-w}_{\cH}.
 \label{eq:appf-transfer-core-approximation}
\end{equation}
Consequently,
\begin{align}
 &\limsup_{n\to\infty}
 \abs{
 \ip{u_n}{\Phi_nF}_{\cH_n}
 -
 \ip{u}{\Phi F}_{\cH}}
 \notag\\
 &\qquad\le
 (M+\norm{u}_{\cH})\norm{\Phi F-w}_{\cH}
 <(M+\norm{u}_{\cH})\varepsilon.
 \label{eq:appf-extend-weak-pairing}
\end{align}
Letting $\varepsilon\downarrow0$ proves weak convergence of the extracted subsequence.
\end{proof}

\begin{lemma}[Mixed inner products]
\label{lem:appf-mixed-inner-products}
If $u_n\rightharpoonup u$ and $v_n\to v$, then
\begin{equation}
 \ip{u_n}{v_n}_{\cH_n}
 \longrightarrow
 \ip{u}{v}_{\cH}.
 \label{eq:appf-mixed-inner-products}
\end{equation}
\end{lemma}

\begin{proof}
Choose $F_j\in\mathscr C$ as in Definition~\ref{def:appf-strong-convergence} for $v_n\to v$.  If $M=\sup_n\norm{u_n}_{\cH_n}$, then
\begin{align}
 &\limsup_{n\to\infty}
 \abs{
 \ip{u_n}{v_n}_{\cH_n}
 -
 \ip{u}{v}_{\cH}}
 \notag\\
 &\quad\le
 M\limsup_{n\to\infty}\norm{v_n-\Phi_nF_j}_{\cH_n}
 +
 \abs{\ip{u}{\Phi F_j-v}_{\cH}}.
 \label{eq:appf-mixed-estimate}
\end{align}
The right-hand side tends to zero as $j\to\infty$ by \eqref{eq:appf-strong-definition} and \eqref{eq:appf-core-limit-approximation}.
\end{proof}

\begin{proposition}[Characterization of strong convergence]
\label{prop:appf-strong-characterization}
A sequence $u_n\in\cH_n$ converges strongly to $u\in\cH$ if and only if it converges weakly to $u$ and
\begin{equation}
 \lim_{n\to\infty}\norm{u_n}_{\cH_n}=\norm{u}_{\cH}.
 \label{eq:appf-norm-convergence}
\end{equation}
\end{proposition}

\begin{proof}
Suppose first that $u_n\to u$ strongly, and choose $F_j\in\mathscr C$ as in Definition~\ref{def:appf-strong-convergence}.  For every $G\in\mathscr C$,
\begin{align}
 &\abs{\ip{u_n}{\Phi_nG}_{\cH_n}-\ip{u}{\Phi G}_{\cH}}
 \notag\\
 &\quad\le
 \norm{u_n-\Phi_nF_j}_{\cH_n}\norm{\Phi_nG}_{\cH_n}
 +\abs{\ip{\Phi_nF_j}{\Phi_nG}_{\cH_n}-\ip{\Phi F_j}{\Phi G}_{\cH}}
 +\norm{u-\Phi F_j}_{\cH}\norm{\Phi G}_{\cH}.
 \label{eq:appf-strong-implies-weak-estimate}
\end{align}
For fixed $j$, the second term tends to zero by \eqref{eq:appf-core-inner-products}, while $\norm{\Phi_nG}_{\cH_n}\to\norm{\Phi G}_{\cH}$.  Taking the upper limit in $n$ and then letting $j\to\infty$ proves the pairing convergence in Definition~\ref{def:appf-weak-convergence}.  The same approximation, with one fixed sufficiently large $j$, shows that $\sup_n\norm{u_n}_{\cH_n}<\infty$ after enlarging the bound to include finitely many initial indices.  Thus $u_n\rightharpoonup u$.

The triangle inequality and \eqref{eq:appf-core-inner-products} further give
\begin{equation}
 \limsup_{n\to\infty}
 \abs{\norm{u_n}_{\cH_n}-\norm{\Phi F_j}_{\cH}}
 \le
 \limsup_{n\to\infty}\norm{u_n-\Phi_nF_j}_{\cH_n}.
 \label{eq:appf-strong-norm-estimate}
\end{equation}
Letting $j\to\infty$ proves \eqref{eq:appf-norm-convergence}.

Conversely, assume $u_n\rightharpoonup u$ and \eqref{eq:appf-norm-convergence}.  Choose $F_j\in\mathscr C$ with $\Phi F_j\to u$.  For each fixed $j$, weak convergence, norm convergence, and \eqref{eq:appf-core-inner-products} yield
\begin{align}
 \lim_{n\to\infty}\norm{u_n-\Phi_nF_j}_{\cH_n}^{2}
 &=\norm{u}_{\cH}^{2}+\norm{\Phi F_j}_{\cH}^{2}
 -2\operatorname{Re}\ip{u}{\Phi F_j}_{\cH}
 \notag\\
 &=\norm{u-\Phi F_j}_{\cH}^{2}.
 \label{eq:appf-weak-plus-norm}
\end{align}
Taking $j\to\infty$ proves \eqref{eq:appf-strong-definition}.
\end{proof}

\begin{corollary}[Strong convergence of linear combinations]
\label{cor:appf-linear-strong}
If $u_n^{(k)}\to u^{(k)}$ for $1\le k\le m$ and $c_1,\ldots,c_m\in\bbC$, then
\begin{equation}
 \sum_{k=1}^{m}c_ku_n^{(k)}
 \longrightarrow
 \sum_{k=1}^{m}c_ku^{(k)}
 \label{eq:appf-linear-combinations}
\end{equation}
strongly.
\end{corollary}

\begin{proof}
Strong convergence of each sequence implies weak convergence, and linearity gives weak convergence of the linear combination.  Lemma~\ref{lem:appf-mixed-inner-products} gives convergence of all pairwise inner products, hence convergence of the norm of the linear combination.  Proposition~\ref{prop:appf-strong-characterization} completes the proof.
\end{proof}

\begin{lemma}[Existence of strongly convergent representatives]
\label{lem:appf-strong-representatives}
For every $u\in\cH$ there exists a sequence $u_n\in\cH_n$ such that $u_n\to u$ strongly.
\end{lemma}

\begin{proof}
Choose $F_j\in\mathscr C$ with $\Phi F_j\to u$.  For each $j$, the core convergence implies
\begin{equation}
 \norm{\Phi_nF_j}_{\cH_n}\longrightarrow\norm{\Phi F_j}_{\cH}.
 \label{eq:appf-fixed-core-norm}
\end{equation}
Choose integers $1=N_1<N_2<\cdots$ such that, whenever $n\ge N_j$,
\begin{equation}
 \abs{
 \norm{\Phi_n(F_j-F_k)}_{\cH_n}
 -
 \norm{\Phi(F_j-F_k)}_{\cH}}
 \le 2^{-j}
 \label{eq:appf-diagonal-core-control}
\end{equation}
for all $1\le k\le j$.  Define $u_n=\Phi_nF_j$ for $N_j\le n<N_{j+1}$.  Fix $k$.  For $n$ in the $j$th block with $j\ge k$, \eqref{eq:appf-diagonal-core-control} gives
\begin{equation}
 \norm{u_n-\Phi_nF_k}_{\cH_n}
 \le
 \norm{\Phi(F_j-F_k)}_{\cH}+2^{-j}.
 \label{eq:appf-diagonal-strong-bound}
\end{equation}
Taking the upper limit in $n$ and then $k\to\infty$ proves strong convergence to $u$.
\end{proof}

\begin{lemma}[Diagonal selection]
\label{lem:appf-diagonal-selection}
Suppose that, for every $k\in\bbN$, $u_n^{(k)}\to u^{(k)}$ strongly, and that $u^{(k)}\to u$ in $\cH$.  Then there exists an increasing sequence $k(n)\to\infty$ such that
\begin{equation}
 u_n^{(k(n))}\longrightarrow u
 \label{eq:appf-diagonal-convergence}
\end{equation}
strongly.  If nonnegative numbers $A_n^{(k)}$ satisfy $A_n^{(k)}\to A^{(k)}$ for each fixed $k$ and $A^{(k)}\to A$, the diagonal may be chosen so that $A_n^{(k(n))}\to A$.
\end{lemma}

\begin{proof}
Choose $G_1,G_2,\ldots\in\mathscr C$ such that the linear span of $\{\Phi G_j:j\in\bbN\}$ is dense in $\cH$.  After passing to a subsequence in the index $k$ if necessary, we may assume
\begin{equation}
 \norm{u^{(k)}-u}_{\cH}<2^{-k}
 \qquad(k\in\bbN).
 \label{eq:appf-diagonal-limit-rate}
\end{equation}
For each $k$, strong convergence of $u_n^{(k)}$ implies weak convergence and convergence of norms by Proposition~\ref{prop:appf-strong-characterization}.  Choose $N_k$ strictly increasing so that, for every $n\ge N_k$,
\begin{equation}
 \abs{\norm{u_n^{(k)}}_{\cH_n}-\norm{u^{(k)}}_{\cH}}<2^{-k}
 \label{eq:appf-diagonal-norm-control}
\end{equation}
and
\begin{equation}
 \abs{\ip{u_n^{(k)}}{\Phi_nG_j}_{\cH_n}-\ip{u^{(k)}}{\Phi G_j}_{\cH}}<2^{-k}
 \qquad(1\le j\le k).
 \label{eq:appf-diagonal-pairing-control}
\end{equation}
If the auxiliary numbers are present, enlarge $N_k$ so that
\begin{equation}
 \abs{A_n^{(k)}-A^{(k)}}<2^{-k}
 \qquad(n\ge N_k).
 \label{eq:appf-diagonal-number-control}
\end{equation}
Define $k(n)=k$ for $N_k\le n<N_{k+1}$.  Then $k(n)\to\infty$.  For every fixed $j$, \eqref{eq:appf-diagonal-pairing-control} and \eqref{eq:appf-diagonal-limit-rate} imply
\begin{equation}
 \ip{u_n^{(k(n))}}{\Phi_nG_j}_{\cH_n}
 \longrightarrow
 \ip{u}{\Phi G_j}_{\cH}.
 \label{eq:appf-diagonal-weak-core}
\end{equation}
The norms $\norm{u_n^{(k(n))}}$ are bounded by \eqref{eq:appf-diagonal-norm-control}, and the density argument used in Lemma~\ref{lem:appf-weak-compactness} extends \eqref{eq:appf-diagonal-weak-core} to every core test vector.  Hence the diagonal sequence converges weakly to $u$.  Moreover,
\begin{equation}
 \norm{u_n^{(k(n))}}_{\cH_n}
 \longrightarrow\norm{u}_{\cH}
 \label{eq:appf-diagonal-norm-limit}
\end{equation}
by \eqref{eq:appf-diagonal-norm-control} and \eqref{eq:appf-diagonal-limit-rate}.  Proposition~\ref{prop:appf-strong-characterization} proves strong convergence.  Finally,
\begin{equation}
 \abs{A_n^{(k(n))}-A}
 \le 2^{-k(n)}+\abs{A^{(k(n))}-A}
 \longrightarrow0,
 \label{eq:appf-diagonal-number-bound}
\end{equation}
which proves the auxiliary assertion.
\end{proof} 
Let $\cE_n$ be densely defined, closed, nonnegative quadratic forms on $\cH_n$, and let $\cE$ be a densely defined, closed, nonnegative quadratic form on $\cH$.  Each form is extended to the whole Hilbert space by assigning the value $+\infty$ outside its form domain.  By the first representation theorem there exist unique nonnegative self-adjoint operators $H_n$ and $H$ satisfying
\begin{equation}
 \cE_n(u)=\norm{H_n^{1/2}u}_{\cH_n}^{2},
 \qquad
 \cE(u)=\norm{H^{1/2}u}_{\cH}^{2}.
 \label{eq:appf-represented-forms}
\end{equation}
The representation theorem and the associated resolvent variational principle are standard consequences of closed-form theory \cite{Kato1995,ReedSimonI1980,FukushimaOshimaTakeda2011}.  The sesquilinear form associated with a quadratic form is denoted by the same symbol and is recovered by polarization: for $u,v\in\Dom(\cE)$,
\begin{equation}
 \cE(u,v)=\frac14\sum_{k=0}^{3} (-i)^k\cE(u+i^kv),
 \label{eq:appf-form-polarization}
\end{equation}
and similarly for $\cE_n$.  In particular, $\cE(u)=\cE(u,u)$.

\Dtopic{technical.65}{Form convergence and spectral calculus}
\begin{definition}[Generalized Mosco convergence]
\label{def:appf-mosco}
The forms $\cE_n$ converge to $\cE$ in the generalized Mosco sense if the following two conditions hold.  Whenever $u_n\rightharpoonup u$,
\begin{equation}
 \cE(u)
 \le
 \liminf_{n\to\infty}\cE_n(u_n).
 \label{eq:appf-mosco-liminf}
\end{equation}
For every $u\in\cH$, there exists a sequence $u_n\to u$ strongly such that
\begin{equation}
 \limsup_{n\to\infty}\cE_n(u_n)
 \le
 \cE(u).
 \label{eq:appf-mosco-recovery}
\end{equation}
Such a sequence is called a recovery sequence for $u$.
\end{definition}

\begin{lemma}[Uniqueness of the Mosco limit]
\label{lem:appf-mosco-uniqueness}
A sequence of closed nonnegative forms has at most one generalized Mosco limit relative to a fixed Hilbert comparison system.
\end{lemma}

\begin{proof}
Suppose $\cE$ and $\mathcal F$ are both Mosco limits.  Fix $u\in\cH$ and choose an $\cE$-recovery sequence $u_n\to u$.  Strong convergence implies weak convergence, so the $\mathcal F$-liminf inequality gives
\begin{equation}
 \mathcal F(u)
 \le
 \liminf_n\cE_n(u_n)
 \le
 \limsup_n\cE_n(u_n)
 \le
 \cE(u).
 \label{eq:appf-first-uniqueness-inequality}
\end{equation}
Interchanging $\cE$ and $\mathcal F$ yields the reverse inequality.
\end{proof}

For $\alpha>0$, write
\begin{equation}
 G_{n,\alpha}=(H_n+\alpha)^{-1},
 \qquad
 G_{\alpha}=(H+\alpha)^{-1}.
 \label{eq:appf-resolvents}
\end{equation}

\begin{lemma}[Variational characterization of the resolvent]
\label{lem:appf-resolvent-variational}
For $f_n\in\cH_n$, the vector $u_n=G_{n,\alpha}f_n$ is the unique minimizer of
\begin{equation}
 \mathscr F_{n,\alpha,f_n}(v)
 =
 \cE_n(v)+\alpha\norm{v}_{\cH_n}^{2}
 -2\operatorname{Re}\ip{f_n}{v}_{\cH_n}.
 \label{eq:appf-cutoff-resolvent-functional}
\end{equation}
It satisfies
\begin{equation}
 \cE_n(u_n,v)+\alpha\ip{u_n}{v}_{\cH_n}
 =
 \ip{f_n}{v}_{\cH_n}
 \label{eq:appf-cutoff-resolvent-equation}
\end{equation}
for every $v\in\Dom(\cE_n)$ and
\begin{equation}
 \cE_n(u_n)+\alpha\norm{u_n}_{\cH_n}^{2}
 =
 \operatorname{Re}\ip{f_n}{u_n}_{\cH_n}.
 \label{eq:appf-cutoff-energy-identity}
\end{equation}
The corresponding statements hold for $G_\alpha$ and $\cE$.
\end{lemma}

\begin{proof}
Let $A_n=H_n+\alpha$.  Since $A_n\ge\alpha I$, the form norm
\begin{equation}
 \norm{v}_{n,\alpha}^{2}
 =
 \cE_n(v)+\alpha\norm{v}_{\cH_n}^{2}
 \label{eq:appf-shifted-form-norm}
\end{equation}
turns $\Dom(\cE_n)$ into a Hilbert space.  The functional $v\mapsto\ip{f_n}{v}$ is continuous in this norm.  The Riesz representation theorem gives a unique $u_n\in\Dom(\cE_n)$ satisfying \eqref{eq:appf-cutoff-resolvent-equation}.  The first representation theorem identifies this vector with $(H_n+\alpha)^{-1}f_n$.  Expanding
\begin{equation}
 \mathscr F_{n,\alpha,f_n}(u_n+w)
 =
 \mathscr F_{n,\alpha,f_n}(u_n)
 +
 \cE_n(w)+\alpha\norm{w}^{2}
 \label{eq:appf-complete-resolvent-square}
\end{equation}
proves uniqueness of the minimizer.  Taking $v=u_n$ in \eqref{eq:appf-cutoff-resolvent-equation} gives \eqref{eq:appf-cutoff-energy-identity}.
\end{proof}

\begin{definition}[Strong resolvent convergence]
\label{def:appf-strong-resolvent}
The operators $H_n$ converge to $H$ in the strong resolvent sense relative to the comparison system if, for every $\alpha>0$, strong convergence $f_n\to f$ implies
\begin{equation}
 G_{n,\alpha}f_n
 \longrightarrow
 G_\alpha f
 \label{eq:appf-strong-resolvent-convergence}
\end{equation}
strongly.
\end{definition}

\begin{theorem}[Mosco convergence implies strong resolvent convergence]
\label{thm:appf-mosco-to-resolvent}
If $\cE_n$ converges to $\cE$ in the generalized Mosco sense, then $H_n$ converges to $H$ in the strong resolvent sense.
\end{theorem}

\begin{proof}
Fix $\alpha>0$ and let $f_n\to f$ strongly.  Set
\begin{equation}
 u_n=G_{n,\alpha}f_n.
 \label{eq:appf-resolvent-minimizers}
\end{equation}
Since $\norm{G_{n,\alpha}}\le\alpha^{-1}$, the sequence $u_n$ is norm bounded.  Lemma~\ref{lem:appf-weak-compactness} gives a weakly convergent subsequence $u_n\rightharpoonup u$.

Fix $v\in\cH$ and choose a recovery sequence $v_n\to v$.  The minimizing property of $u_n$ gives
\begin{equation}
 \mathscr F_{n,\alpha,f_n}(u_n)
 \le
 \mathscr F_{n,\alpha,f_n}(v_n).
 \label{eq:appf-minimizer-comparison}
\end{equation}
The Mosco liminf inequality, Lemma~\ref{lem:appf-norm-lsc}, and Lemma~\ref{lem:appf-mixed-inner-products} imply
\begin{equation}
 \mathscr F_{\alpha,f}(u)
 \le
 \liminf_{n\to\infty}\mathscr F_{n,\alpha,f_n}(u_n),
 \label{eq:appf-functional-liminf}
\end{equation}
where
\begin{equation}
 \mathscr F_{\alpha,f}(w)
 =
 \cE(w)+\alpha\norm{w}_{\cH}^{2}
 -2\operatorname{Re}\ip{f}{w}_{\cH}.
 \label{eq:appf-limit-resolvent-functional}
\end{equation}
The recovery property and strong convergence give
\begin{equation}
 \limsup_{n\to\infty}\mathscr F_{n,\alpha,f_n}(v_n)
 \le
 \mathscr F_{\alpha,f}(v).
 \label{eq:appf-functional-limsup}
\end{equation}
Thus $u$ minimizes \eqref{eq:appf-limit-resolvent-functional}, and Lemma~\ref{lem:appf-resolvent-variational} gives $u=G_\alpha f$.  Since every weakly convergent subsequence has this limit, the whole sequence converges weakly to $G_\alpha f$.

The energy identity \eqref{eq:appf-cutoff-energy-identity} and Lemma~\ref{lem:appf-mixed-inner-products} yield
\begin{equation}
 \cE_n(u_n)+\alpha\norm{u_n}^{2}
 \longrightarrow
 \cE(G_\alpha f)+\alpha\norm{G_\alpha f}^{2}.
 \label{eq:appf-total-energy-convergence}
\end{equation}
The liminf inequality gives
\begin{equation}
 \cE(G_\alpha f)
 \le
 \liminf_n\cE_n(u_n).
 \label{eq:appf-energy-liminf-resolvent}
\end{equation}
Subtracting \eqref{eq:appf-energy-liminf-resolvent} from \eqref{eq:appf-total-energy-convergence} gives
\begin{equation}
 \limsup_n\norm{u_n}^{2}
 \le
 \norm{G_\alpha f}^{2}.
 \label{eq:appf-resolvent-norm-limsup}
\end{equation}
Lemma~\ref{lem:appf-norm-lsc} supplies the reverse lower bound.  Proposition~\ref{prop:appf-strong-characterization} proves strong convergence.
\end{proof}

\begin{lemma}[Dual representation of a shifted form]
\label{lem:appf-dual-form}
For $\alpha>0$ and $u\in\cH$,
\begin{equation}
 \cE(u)+\alpha\norm{u}_{\cH}^{2}
 =
 \sup_{f\in\cH}
 \left
 \{
 2\operatorname{Re}\ip{f}{u}_{\cH}
 -
 \ip{f}{G_\alpha f}_{\cH}
 \right\},
 \label{eq:appf-dual-form-representation}
\end{equation}
with both sides interpreted as $+\infty$ when $u\notin\Dom(\cE)$.  The same identity holds for every cutoff form.
\end{lemma}

\begin{proof}
Put $A=H+\alpha$.  If $u\in\Dom(A^{1/2})$, then for $f\in\cH$ and $h=A^{-1/2}f$ one has
\begin{align}
 2\operatorname{Re}\ip{f}{u}-\ip{f}{A^{-1}f}
 &=
 2\operatorname{Re}\ip{h}{A^{1/2}u}
 -\norm{h}^{2}
 \notag\\
 &=
 \norm{A^{1/2}u}^{2}
 -
 \norm{h-A^{1/2}u}^{2}.
 \label{eq:appf-dual-completing-square}
\end{align}
The range of $A^{-1/2}$ is $\Dom(A^{1/2})$, which is dense in $\cH$, so the supremum equals $\norm{A^{1/2}u}^{2}=\cE(u)+\alpha\norm{u}^{2}$.

If $u\notin\Dom(A^{1/2})$, let $E_A$ denote the spectral resolution of $A$ and define
\begin{equation}
 f_R=A E_A([0,R])u.
 \label{eq:appf-spectral-test-vector}
\end{equation}
Then $f_R\in\cH$ and
\begin{equation}
 2\operatorname{Re}\ip{f_R}{u}-\ip{f_R}{A^{-1}f_R}
 =
 \int_{[0,R]}\lambda\,\mathrm d\mu_u^A(\lambda).
 \label{eq:appf-spectral-dual-growth}
\end{equation}
The right-hand side tends to $+\infty$ because $u$ is outside the form domain.
\end{proof}

\begin{theorem}[Strong resolvent convergence implies Mosco convergence]
\label{thm:appf-resolvent-to-mosco}
If $H_n$ converges to $H$ in the strong resolvent sense, then $\cE_n$ converges to $\cE$ in the generalized Mosco sense.
\end{theorem}

\begin{proof}
Let $u_n\rightharpoonup u$.  If $\liminf_n\cE_n(u_n)=+\infty$, the liminf condition is immediate.  Otherwise pass to a subsequence for which
\begin{equation}
 \cE_n(u_n)\longrightarrow L<\infty.
 \label{eq:appf-finite-energy-subsequence}
\end{equation}
Weak convergence gives $M=\sup_n\norm{u_n}<\infty$.  Fix $\alpha>0$ and $f\in\cH$, and choose $f_n\to f$ strongly by Lemma~\ref{lem:appf-strong-representatives}.  The cutoff dual representation gives
\begin{equation}
 \cE_n(u_n)+\alpha\norm{u_n}^{2}
 \ge
 2\operatorname{Re}\ip{f_n}{u_n}
 -
 \ip{f_n}{G_{n,\alpha}f_n}.
 \label{eq:appf-cutoff-dual-bound}
\end{equation}
Weak convergence, strong resolvent convergence, and Lemma~\ref{lem:appf-mixed-inner-products} imply
\begin{equation}
 \cE(u)+\alpha\norm{u}^{2}
 \le
 L+\alpha M^{2}
 \label{eq:appf-shifted-liminf}
\end{equation}
by taking the supremum over $f$ and using Lemma~\ref{lem:appf-dual-form}.  Letting $\alpha\downarrow0$ proves
\begin{equation}
 \cE(u)\le L,
 \label{eq:appf-mosco-liminf-conclusion}
\end{equation}
which is the Mosco liminf condition.

It remains to construct a recovery sequence.  Let $u\in\Dom(\cE)$ and choose $z_n\to u$ strongly.  For $\alpha>0$, define
\begin{equation}
 u^{(\alpha)}=\alpha G_\alpha u,
 \qquad
 u_n^{(\alpha)}=\alpha G_{n,\alpha}z_n.
 \label{eq:appf-yosida-vectors}
\end{equation}
Strong resolvent convergence gives $u_n^{(\alpha)}\to u^{(\alpha)}$ for fixed $\alpha$.  The resolvent equation yields
\begin{equation}
 \cE_n(u_n^{(\alpha)})
 =
 \alpha\operatorname{Re}\ip{z_n}{u_n^{(\alpha)}}
 -
 \alpha\norm{u_n^{(\alpha)}}^{2},
 \label{eq:appf-yosida-cutoff-energy}
\end{equation}
so
\begin{equation}
 \cE_n(u_n^{(\alpha)})
 \longrightarrow
 \cE(u^{(\alpha)}).
 \label{eq:appf-yosida-energy-convergence}
\end{equation}
The spectral theorem gives
\begin{equation}
 \norm{u^{(\alpha)}-u}^{2}
 =
 \int_{[0,\infty)}
 \left(\frac{x}{x+\alpha}\right)^{2}
 \,\mathrm d\mu_u(x)
 \longrightarrow0
 \label{eq:appf-yosida-vector-limit}
\end{equation}
as $\alpha\to\infty$, and
\begin{equation}
 \cE(u^{(\alpha)})
 =
 \int_{[0,\infty)}
 x\left(\frac{\alpha}{x+\alpha}\right)^{2}
 \,\mathrm d\mu_u(x)
 \longrightarrow
 \cE(u)
 \label{eq:appf-yosida-energy-limit}
\end{equation}
by dominated convergence.  Lemma~\ref{lem:appf-diagonal-selection}, applied to a sequence $\alpha_k\to\infty$, produces a strong recovery sequence with energy converging to $\cE(u)$.  If $\cE(u)=+\infty$, any strongly convergent representative is a recovery sequence because \eqref{eq:appf-mosco-recovery} is then automatic.
\end{proof}

\begin{corollary}[Mosco-resolvent equivalence]
\label{cor:appf-mosco-resolvent}
Generalized Mosco convergence is equivalent to strong resolvent convergence relative to the comparison system.
\end{corollary}

\begin{proof}
The two implications are Theorems~\ref{thm:appf-mosco-to-resolvent} and \ref{thm:appf-resolvent-to-mosco}.
\end{proof}

\begin{lemma}[Bounded functional calculus]
\label{lem:appf-bounded-functional-calculus}
Assume strong resolvent convergence.  Let $b:[0,\infty]\to\bbC$ be continuous on the one-point compactification.  If $f_n\to f$ strongly, then
\begin{equation}
 b(H_n)f_n\longrightarrow b(H)f
 \label{eq:appf-functional-calculus-convergence}
\end{equation}
strongly.
\end{lemma}

\begin{proof}
Fix $\alpha>0$ and set $R_n=G_{n,\alpha}$ and $R=G_\alpha$.  Their spectra lie in $[0,\alpha^{-1}]$.  Strong resolvent convergence and repeated use of Corollary~\ref{cor:appf-linear-strong} show that
\begin{equation}
 p(R_n)f_n\longrightarrow p(R)f
 \label{eq:appf-polynomial-resolvent-convergence}
\end{equation}
for every polynomial $p$.  Define
\begin{equation}
 g(s)=b(s^{-1}-\alpha)\quad(s>0),
 \qquad
 g(0)=b(\infty).
 \label{eq:appf-transformed-functional-calculus}
\end{equation}
The function $g$ is continuous on $[0,\alpha^{-1}]$.  Uniform polynomial approximation and the spectral theorem imply \eqref{eq:appf-functional-calculus-convergence}, because $g(R_n)=b(H_n)$ and $g(R)=b(H)$.
\end{proof}

Write
\begin{equation}
 S_n(t)=e^{-tH_n},
 \qquad
 S(t)=e^{-tH}.
 \label{eq:appf-semigroups}
\end{equation}

\begin{theorem}[Mosco-semigroup equivalence]
\label{thm:appf-mosco-semigroup}
The following assertions are equivalent: $\cE_n$ converges to $\cE$ in the generalized Mosco sense; $H_n$ converges to $H$ in the strong resolvent sense; for every $t>0$, strong convergence $f_n\to f$ implies
\begin{equation}
 S_n(t)f_n\longrightarrow S(t)f
 \label{eq:appf-semigroup-convergence}
\end{equation}
strongly.
\end{theorem}

\begin{proof}
Apply the varying-Hilbert-space equivalence of
\cite[Theorem~2.4]{r21} to the comparison system in
Definition~\ref{def:appf-comparison-system}; the fixed-space
antecedent is \cite[Theorem~2.4.1 and Corollary~2.6.1]{Mosco1994}.  This is
Theorem~\ref{thm:ch11-mosco-semigroup-equivalence} in the appendix
notation.  Corollary~\ref{cor:appf-mosco-resolvent} identifies the
form and resolvent notions, and
Lemma~\ref{lem:appf-bounded-functional-calculus} applies to
\(b(x)=e^{-tx}\).  The reverse implication follows from the
Laplace representation of the resolvents and contractivity, with
Proposition~\ref{prop:appf-strong-characterization} converting
convergence of pairings and norms into strong convergence.
\end{proof} 

Let $E_n$ and $E$ denote the projection-valued spectral measures of $H_n$ and $H$.  If $f_n\to f$ strongly, define finite positive measures on the compact space $[0,\infty]$ by
\begin{equation}
 \mu_n^{f_n}(B)=\ip{f_n}{E_n(B)f_n}_{\cH_n},
 \qquad
 \mu^{f}(B)=\ip{f}{E(B)f}_{\cH}.
 \label{eq:appf-spectral-measures}
\end{equation}

\begin{lemma}[Weak convergence of spectral measures]
\label{lem:appf-spectral-measure-convergence}
Under strong resolvent convergence, $f_n\to f$ strongly implies
\begin{equation}
 \int b\,\dd\mu_n^{f_n}
 \longrightarrow
 \int b\,\dd\mu^{f}
 \label{eq:appf-spectral-measure-weak}
\end{equation}
for every continuous $b:[0,\infty]\to\bbC$.
\end{lemma}

\begin{proof}
The integrals in \eqref{eq:appf-spectral-measure-weak} are
\begin{equation}
 \ip{f_n}{b(H_n)f_n}_{\cH_n}
 \quad\text{and}\quad
 \ip{f}{b(H)f}_{\cH}.
 \label{eq:appf-spectral-measure-functional-calculus}
\end{equation}
Lemma~\ref{lem:appf-bounded-functional-calculus} and Lemma~\ref{lem:appf-mixed-inner-products} give the convergence.
\end{proof}

\begin{theorem}[Convergence of spectral projections at continuity sets]
\label{thm:appf-spectral-projection-convergence}
Assume strong resolvent convergence and let $f_n\to f$ strongly.  If $B\subset[0,\infty]$ is Borel and
\begin{equation}
 \mu^{f}(\partial B)=0,
 \label{eq:appf-continuity-set}
\end{equation}
then
\begin{equation}
 E_n(B)f_n\longrightarrow E(B)f
 \label{eq:appf-projection-convergence}
\end{equation}
strongly.
\end{theorem}

\begin{proof}
Lemma~\ref{lem:appf-spectral-measure-convergence} and the portmanteau theorem give
\begin{equation}
 \norm{E_n(B)f_n}_{\cH_n}^{2}=\mu_n^{f_n}(B)
 \longrightarrow\mu^{f}(B)=\norm{E(B)f}_{\cH}^{2}.
 \label{eq:appf-projection-norm-convergence}
\end{equation}
It remains to prove weak convergence of the projected vectors.  Fix $G\in\mathscr C$ and define complex measures
\begin{equation}
 \nu_n(A)=\ip{\Phi_nG}{E_n(A)f_n}_{\cH_n},
 \qquad
 \nu(A)=\ip{\Phi G}{E(A)f}_{\cH}.
 \label{eq:appf-complex-spectral-measures}
\end{equation}
The bounded functional calculus gives convergence of $\int b\,\dd\nu_n$ to $\int b\,\dd\nu$ for every continuous function $b$ on $[0,\infty]$.  The spectral Cauchy-Schwarz inequality yields
\begin{equation}
 \abs{\nu_n(A)}^2\le\mu_n^{\Phi_nG}(A)\mu_n^{f_n}(A),
 \qquad
 \abs{\nu(A)}^2\le\mu^{\Phi G}(A)\mu^{f}(A).
 \label{eq:appf-spectral-cauchy-schwarz}
\end{equation}
In particular, $\nu$ is absolutely continuous with respect to $\mu^f$ in the sense that $\mu^f(A)=0$ implies $\nu(A)=0$, so $\abs{\nu}(\partial B)=0$.

To justify convergence on $B$ explicitly, let $\varepsilon>0$.  By regularity of $\mu^f$ and \eqref{eq:appf-continuity-set}, choose an open neighborhood $O$ of $\partial B$ whose closure satisfies
\begin{equation}
 \mu^f(\overline O)<\varepsilon^2.
 \label{eq:appf-boundary-neighborhood}
\end{equation}
The portmanteau theorem gives $\limsup_n\mu_n^{f_n}(\overline O)\le\mu^f(\overline O)$.  Since the total masses of $\mu_n^{\Phi_nG}$ converge and are therefore uniformly bounded, \eqref{eq:appf-spectral-cauchy-schwarz} implies
\begin{equation}
 \limsup_{n\to\infty}\abs{\nu_n}(O)\le C_G\varepsilon
 \label{eq:appf-boundary-complex-control}
\end{equation}
for a constant $C_G$ independent of $n$.  Choose a continuous function $b:[0,\infty]\to[0,1]$ that agrees with $\mathbf1_B$ outside $O$.  Then
\begin{align}
 \limsup_{n\to\infty}\abs{\nu_n(B)-\nu(B)}
 &\le \limsup_n\abs{\nu_n(B)-\textstyle\int b\,\dd\nu_n}
 +\limsup_n\abs{\textstyle\int b\,\dd\nu_n-\textstyle\int b\,\dd\nu}
 \notag\\
 &\qquad+\abs{\textstyle\int b\,\dd\nu-\nu(B)}
 \le C_G\varepsilon+\abs{\nu}(O).
 \label{eq:appf-complex-measure-approximation}
\end{align}
The last term tends to zero with $\varepsilon$ because $\abs{\nu}(\partial B)=0$ and the neighborhoods may be chosen decreasing to the boundary.  Hence
\begin{equation}
 \nu_n(B)\longrightarrow\nu(B).
 \label{eq:appf-complex-measure-set-convergence}
\end{equation}
Thus $E_n(B)f_n\rightharpoonup E(B)f$.  Combining this weak convergence with \eqref{eq:appf-projection-norm-convergence} and Proposition~\ref{prop:appf-strong-characterization} proves strong convergence.
\end{proof}

\begin{corollary}[Interval projections]
\label{cor:appf-interval-projections}
Assume strong resolvent convergence as in Theorem~\ref{thm:appf-spectral-projection-convergence}.  If $a,b\in[0,\infty]$ satisfy $a<b$ and the spectral measure of $f$ assigns zero mass to $\{a,b\}$, then
\begin{equation}
 E_n((a,b))f_n\longrightarrow E((a,b))f
 \label{eq:appf-open-interval-convergence}
\end{equation}
strongly for every strongly convergent sequence $f_n\to f$.  The same conclusion holds for any choice of open or closed endpoints whose boundary has zero limiting spectral mass.
\end{corollary}

\begin{proof}
Apply Theorem~\ref{thm:appf-spectral-projection-convergence} to the chosen interval.
\end{proof} 

\Dtopic{technical.66}{Vacuum projections and physical transfer gaps}
\begin{definition}[Vacuum-compatible comparison system]
\label{def:appf-vacuum-compatible}
A vacuum-compatible comparison system is a Hilbert comparison system together with normalized vectors
\begin{equation}
 \Omega_n\in\cH_n,
 \qquad
 \Omega\in\cH,
 \qquad
 \norm{\Omega_n}=\norm{\Omega}=1,
 \label{eq:appf-vacuum-vectors}
\end{equation}
for which $\Omega_n\to\Omega$ strongly.  The corresponding rank-one projections are
\begin{equation}
 P_nu=\Omega_n\ip{\Omega_n}{u}_{\cH_n},
 \qquad
 Pu=\Omega\ip{\Omega}{u}_{\cH},
 \label{eq:appf-vacuum-projections}
\end{equation}
and $Q_n=I-P_n$, $Q=I-P$.
\end{definition}

\begin{proposition}[Convergence of vacuum projections]
\label{prop:appf-vacuum-projections}
If $u_n\rightharpoonup u$, then
\begin{equation}
 P_nu_n\rightharpoonup Pu.
 \label{eq:appf-vacuum-projection-weak}
\end{equation}
If $u_n\to u$ strongly, then
\begin{equation}
 P_nu_n\longrightarrow Pu,
 \qquad
 Q_nu_n\longrightarrow Qu
 \label{eq:appf-vacuum-projection-strong}
\end{equation}
strongly, and
\begin{equation}
 \norm{Q_nu_n}_{\cH_n}
 \longrightarrow
 \norm{Qu}_{\cH}.
 \label{eq:appf-centered-norm-convergence}
\end{equation}
\end{proposition}

\begin{proof}
Lemma~\ref{lem:appf-mixed-inner-products} gives
\begin{equation}
 \ip{\Omega_n}{u_n}_{\cH_n}
 \longrightarrow
 \ip{\Omega}{u}_{\cH}
 \label{eq:appf-vacuum-components}
\end{equation}
when $u_n$ is weakly convergent, because $\Omega_n\to\Omega$ strongly.  Equation~\eqref{eq:appf-vacuum-projection-weak} follows by testing against strongly convergent vectors.  If $u_n\to u$, then \eqref{eq:appf-vacuum-components}, Corollary~\ref{cor:appf-linear-strong}, and the strong convergence of $\Omega_n$ give $P_nu_n\to Pu$.  Subtraction gives convergence of $Q_nu_n$, and convergence of its norm follows from Proposition~\ref{prop:appf-strong-characterization}.
\end{proof}

\begin{theorem}[Transfer of an approximate Poincar\'e inequality]
\label{thm:appf-gap-transfer-defect}
Assume generalized Mosco convergence in a vacuum-compatible comparison system.  Suppose
\begin{equation}
 \cE_n(v)
 \ge
 m_n\norm{Q_nv}_{\cH_n}^{2}
 -
 \varepsilon_n\norm{v}_{\cH_n}^{2}
 \qquad(v\in\Dom(\cE_n)),
 \label{eq:appf-defective-cutoff-gap}
\end{equation}
where
\begin{equation}
 m_*:=\liminf_{n\to\infty}m_n>0,
 \qquad
 \varepsilon_n\longrightarrow0.
 \label{eq:appf-gap-parameter-limits}
\end{equation}
Then
\begin{equation}
 \cE(u)
 \ge
 m_*\norm{Qu}_{\cH}^{2}
 \qquad(u\in\Dom(\cE)).
 \label{eq:appf-limit-poincare}
\end{equation}
If, in addition,
\begin{equation}
 \cE_n(\Omega_n)=0
 \qquad(n\in\bbN),
 \label{eq:appf-cutoff-vacuum-zero-energy}
\end{equation}
then $\cE(\Omega)=0$, the operator $H$ associated with $\cE$ satisfies
\begin{equation}
 \ker H=\bbC\Omega,
 \qquad
 \spec(H)\subset\{0\}\cup[m_*,\infty).
 \label{eq:appf-limit-gap-spectrum}
\end{equation}
\end{theorem}

\begin{proof}
Fix $u\in\Dom(\cE)$ and choose a recovery sequence $u_n\to u$.  Proposition~\ref{prop:appf-vacuum-projections} gives
\begin{equation}
 \norm{Q_nu_n}_{\cH_n}^{2}
 \longrightarrow
 \norm{Qu}_{\cH}^{2},
 \qquad
 \norm{u_n}_{\cH_n}^{2}
 \longrightarrow
 \norm{u}_{\cH}^{2}.
 \label{eq:appf-gap-recovery-norms}
\end{equation}
For every $\delta>0$, one has $m_n\ge m_*-\delta$ for all sufficiently large $n$.  Applying \eqref{eq:appf-defective-cutoff-gap} to $u_n$ and taking the upper limit yields
\begin{align}
 (m_*-\delta)\norm{Qu}_{\cH}^{2}
 &\le
 \limsup_{n\to\infty}\cE_n(u_n)
 \le
 \cE(u).
 \label{eq:appf-gap-transfer-chain}
\end{align}
Letting $\delta\downarrow0$ proves \eqref{eq:appf-limit-poincare}.

The Mosco liminf inequality applied to the strongly convergent sequence $\Omega_n\to\Omega$ and \eqref{eq:appf-cutoff-vacuum-zero-energy} gives
\begin{equation}
 0\le\cE(\Omega)\le\liminf_n\cE_n(\Omega_n)=0.
 \label{eq:appf-limit-vacuum-zero}
\end{equation}
Thus $\Omega\in\ker H$.  If $u\in\ker H$, then $u\in\Dom(\cE)$ and $\cE(u)=0$.  Equation~\eqref{eq:appf-limit-poincare} implies $Qu=0$, so $u\in\bbC\Omega$.  The form lower bound on $Q\cH$ and the spectral theorem give the spectral inclusion in \eqref{eq:appf-limit-gap-spectrum}.
\end{proof}

\begin{corollary}[Semigroup, resolvent, and susceptibility bounds]
\label{cor:appf-gap-functional-bounds}
Under the hypotheses of Theorem~\ref{thm:appf-gap-transfer-defect}, including \eqref{eq:appf-cutoff-vacuum-zero-energy},
\begin{equation}
 \norm{e^{-tH}Q}\le e^{-m_*t}
 \qquad(t\ge0),
 \label{eq:appf-limit-semigroup-gap}
\end{equation}
\begin{equation}
 \norm{(H+\alpha)^{-1}Q}
 \le
 \frac{1}{m_*+\alpha}
 \qquad(\alpha>0),
 \label{eq:appf-limit-resolvent-gap}
\end{equation}
and
\begin{equation}
 \int_0^\infty
 \abs{\ip{u}{e^{-tH}v}_{\cH}}
 \,\dd t
 \le
 \frac{1}{m_*}\norm{u}_{\cH}\norm{v}_{\cH}
 \label{eq:appf-susceptibility-bound}
\end{equation}
for all $u,v\in Q\cH$.
\end{corollary}

\begin{proof}
The spectral inclusion \eqref{eq:appf-limit-gap-spectrum} implies \eqref{eq:appf-limit-semigroup-gap} and \eqref{eq:appf-limit-resolvent-gap} by functional calculus.  The Cauchy-Schwarz inequality and \eqref{eq:appf-limit-semigroup-gap} give
\begin{equation}
 \abs{\ip{u}{e^{-tH}v}}
 \le
 e^{-m_*t}\norm{u}\norm{v}.
 \label{eq:appf-integrable-correlation-bound}
\end{equation}
Integration over $t\ge0$ proves \eqref{eq:appf-susceptibility-bound}.
\end{proof}

\begin{theorem}[Absence of low-energy spectral pollution]
\label{thm:appf-no-spectral-pollution}
Under the hypotheses of Theorem~\ref{thm:appf-gap-transfer-defect}, including \eqref{eq:appf-cutoff-vacuum-zero-energy}, no nonzero limiting spectral subspace can occur in $(0,m_*)$.  More precisely,
\begin{equation}
 E((0,m_*))=0.
 \label{eq:appf-no-limit-low-spectrum}
\end{equation}
If $K\subset(0,m_*)$ is compact, then $E(K)=0$.  These conclusions do not require compact resolvent or convergence of individual cutoff eigenvalues.
\end{theorem}

\begin{proof}
The spectral inclusion \eqref{eq:appf-limit-gap-spectrum} gives \eqref{eq:appf-no-limit-low-spectrum}.  Alternatively, if $E(K)\ne0$, a unit vector $u\in\Ran E(K)$ would satisfy $u\perp\Omega$ and
\begin{equation}
 \cE(u)
 =
 \int_K\lambda\,\mathrm d\mu_u(\lambda)
 <
 m_*\norm{u}^{2},
 \label{eq:appf-low-spectrum-contradiction}
\end{equation}
contradicting \eqref{eq:appf-limit-poincare}.
\end{proof}

\begin{definition}[Time-normalized transfer form]
\label{def:appf-transfer-form}
Let $a_n>0$ and let $T_n$ be positive self-adjoint contractions on $\cH_n$ with $T_n\Omega_n=\Omega_n$.  The time-normalized transfer form is
\begin{equation}
 \mathfrak t_n(u)
 =
 \frac{1}{a_n}\ip{u}{(I-T_n)u}_{\cH_n},
 \qquad
 u\in\cH_n.
 \label{eq:appf-time-normalized-form}
\end{equation}
If $T_n=e^{-a_nH_n}$, then
\begin{equation}
 \mathfrak t_n(u)
 =
 \int_{[0,\infty)}
 \frac{1-e^{-a_n\lambda}}{a_n}
 \,\mathrm d\mu_u^{(n)}(\lambda).
 \label{eq:appf-transfer-spectral-formula}
\end{equation}
\end{definition}

\begin{proposition}[Exact conversion of transfer and Hamiltonian gaps]
\label{prop:appf-transfer-gap-conversion}
Assume $T_n=e^{-a_nH_n}$, $\ker H_n=\bbC\Omega_n$, and
\begin{equation}
 \spec(H_n)\subset\{0\}\cup[m_n,\infty)
 \label{eq:appf-cutoff-hamiltonian-gap}
\end{equation}
with $m_n>0$.  Then
\begin{equation}
 \mathfrak t_n(u)
 \ge
 \gamma_n\norm{Q_nu}^{2},
 \qquad
 \gamma_n=
 \frac{1-e^{-a_nm_n}}{a_n}.
 \label{eq:appf-transfer-form-gap}
\end{equation}
Conversely, if
\begin{equation}
 \mathfrak t_n(u)
 \ge
 \gamma_n\norm{Q_nu}^{2}
 \label{eq:appf-transfer-form-assumed-gap}
\end{equation}
with $0<a_n\gamma_n<1$, then
\begin{equation}
 \spec(H_n)
 \subset
 \{0\}\cup
 \left[-\frac{1}{a_n}\log(1-a_n\gamma_n),\infty\right).
 \label{eq:appf-hamiltonian-gap-from-transfer}
\end{equation}
\end{proposition}

\begin{proof}
The function
\begin{equation}
 f_a(\lambda)=\frac{1-e^{-a\lambda}}{a}
 \label{eq:appf-transfer-symbol}
\end{equation}
is increasing on $[0,\infty)$.  The spectral theorem and \eqref{eq:appf-cutoff-hamiltonian-gap} therefore give \eqref{eq:appf-transfer-form-gap}.  Conversely, \eqref{eq:appf-transfer-form-assumed-gap} implies that the spectral multiplier $f_{a_n}(H_n)$ is bounded below by $\gamma_n$ on $Q_n\cH_n$.  Hence every spectral value $\lambda>0$ satisfies
\begin{equation}
 1-e^{-a_n\lambda}\ge a_n\gamma_n,
 \label{eq:appf-transfer-symbol-bound}
\end{equation}
which is equivalent to the lower bound in \eqref{eq:appf-hamiltonian-gap-from-transfer}.
\end{proof}

\begin{corollary}[Physical scaling of a transfer gap]
\label{cor:appf-physical-scaling}
If $m_n\to m\in(0,\infty)$ and $a_n\to0$, then
\begin{equation}
 \frac{1-e^{-a_nm_n}}{a_n}\longrightarrow m.
 \label{eq:appf-physical-transfer-limit}
\end{equation}
A cutoff-independent lower bound on the dimensionless quantity
$1-\norm{T_nQ_n}$ is therefore not the scaling statement required for a finite continuum mass; the physically normalized quantity is its quotient by $a_n$.
\end{corollary}

\begin{proof}
Equation~\eqref{eq:appf-physical-transfer-limit} follows from
\begin{equation}
 \frac{1-e^{-x}}{x}\longrightarrow1
 \qquad(x\downarrow0).
 \label{eq:appf-elementary-exponential-limit}
\end{equation}
The final assertion is the exact content of \eqref{eq:appf-transfer-form-gap}.
\end{proof}

\begin{corollary}[Continuum gap from time-normalized transfer forms]
\label{cor:appf-continuum-gap-transfer-forms}
Assume that $\mathfrak t_n$ converges to a closed form $\mathfrak t$ in the generalized Mosco sense, that the comparison system is vacuum compatible, and that $T_n\Omega_n=\Omega_n$ for every $n$.  Suppose further that
\begin{equation}
 \mathfrak t_n(u)
 \ge
 \gamma_n\norm{Q_nu}^{2},
 \qquad
 \liminf_{n\to\infty}\gamma_n=\gamma_*>0.
 \label{eq:appf-uniform-physical-transfer-coercivity}
\end{equation}
Then the operator associated with $\mathfrak t$ satisfies
\begin{equation}
 \spec(H)\subset\{0\}\cup[\gamma_*,\infty).
 \label{eq:appf-continuum-transfer-gap}
\end{equation}
\end{corollary}

\begin{proof}
Since $T_n\Omega_n=\Omega_n$, Definition~\ref{def:appf-transfer-form} gives $\mathfrak t_n(\Omega_n)=0$.  Apply Theorem~\ref{thm:appf-gap-transfer-defect} with $\varepsilon_n=0$ and $m_n=\gamma_n$.
\end{proof} 
Persistence of a gap does not require compact resolvent.  The sufficient discrete-eigenvalue and spectral-multiplicity approximation theorems below use an additional compactness input.  The following formulation isolates that additional input in an ambient Hilbert space.

\Dtopic{technical.67}{Collective compactness and reflected-form reconstruction}
\begin{definition}[Realized comparison system]
\label{def:appf-realized-system}
A realized comparison system is a Hilbert comparison system together with a Hilbert space $\mathcal K$ and isometries
\begin{equation}
 J_n:\cH_n\longrightarrow\mathcal K,
 \qquad
 J:\cH\longrightarrow\mathcal K
 \label{eq:appf-ambient-isometries}
\end{equation}
such that
\begin{equation}
 J_n\Phi_nF\longrightarrow J\Phi F
 \quad\text{in }\mathcal K
 \label{eq:appf-ambient-core-convergence}
\end{equation}
for every $F\in\mathscr C$.  The extended resolvents on $\mathcal K$ are
\begin{equation}
 \widetilde G_{n,\alpha}=J_nG_{n,\alpha}J_n^*,
 \qquad
 \widetilde G_\alpha=JG_\alpha J^*.
 \label{eq:appf-extended-resolvents}
\end{equation}
\end{definition}

\begin{definition}[Collective compactness]
\label{def:appf-collective-compactness}
A sequence of bounded operators $A_n$ on $\mathcal K$ is collectively compact if
\begin{equation}
 \bigcup_{n\in\bbN}A_n
 \{x\in\mathcal K:\norm{x}\le1\}
 \label{eq:appf-collectively-compact-set}
\end{equation}
has compact closure in $\mathcal K$.
\end{definition}

\begin{theorem}[Collective compactness upgrades strong to norm convergence]
\label{thm:appf-collective-norm-convergence}
Let $A_n$ and $A$ be bounded self-adjoint operators on $\mathcal K$.  Assume $A_nx\to Ax$ for every $x\in\mathcal K$ and that $\{A_n\}$ is collectively compact.  Then $A$ is compact and
\begin{equation}
 \norm{A_n-A}_{\mathcal B(\mathcal K)}\longrightarrow0.
 \label{eq:appf-operator-norm-convergence}
\end{equation}
\end{theorem}

\begin{proof}
Let $x_k$ be a bounded sequence in $\mathcal K$.  For each fixed $k$, strong convergence at the vector $x_k$ permits the choice of an integer $n_k\ge k$ such that
\begin{equation}
 \norm{A_{n_k}x_k-Ax_k}<k^{-1}.
 \label{eq:appf-pointwise-diagonal-approximation}
\end{equation}
Collective compactness gives a subsequence for which $A_{n_k}x_k$ converges strongly.  Equation~\eqref{eq:appf-pointwise-diagonal-approximation} then shows that $Ax_k$ converges along the same subsequence.  Hence $A$ is compact.

Suppose \eqref{eq:appf-operator-norm-convergence} fails.  Then, after passing to a subsequence, there exist unit vectors $x_n$ and $\varepsilon>0$ such that
\begin{equation}
 \norm{(A_n-A)x_n}\ge\varepsilon.
 \label{eq:appf-norm-convergence-contradiction}
\end{equation}
Pass to a subsequence with $x_n\rightharpoonup x$.  Collective compactness gives a further subsequence for which $A_nx_n\to y$ strongly.  For every $z\in\mathcal K$, self-adjointness, weak convergence of $x_n$, and strong convergence of $A_nz$ give
\begin{equation}
 \langle y,z\rangle
 =
 \lim_{n\to\infty}\langle A_nx_n,z\rangle
 =
 \lim_{n\to\infty}\langle x_n,A_nz\rangle
 =
 \langle x,Az\rangle
 =
 \langle Ax,z\rangle.
 \label{eq:appf-collective-limit-identification}
\end{equation}
Thus $y=Ax$, and hence $A_nx_n\to Ax$ along the chosen subsequence.  Compactness of $A$ gives $Ax_n\to Ax$ strongly.  This contradicts \eqref{eq:appf-norm-convergence-contradiction}.
\end{proof}

\begin{theorem}[Norm-resolvent convergence in an ambient realization]
\label{thm:appf-ambient-norm-resolvent}
Assume that, for some $\alpha>0$, the extended resolvents in \eqref{eq:appf-extended-resolvents} converge strongly on $\mathcal K$ and are collectively compact.  Then
\begin{equation}
 \norm{\widetilde G_{n,\alpha}-\widetilde G_\alpha}
 \longrightarrow0,
 \label{eq:appf-ambient-norm-resolvent-convergence}
\end{equation}
$\widetilde G_\alpha$ is compact, and the same conclusion holds for every positive resolvent parameter.
\end{theorem}

\begin{proof}
The first two assertions follow from Theorem~\ref{thm:appf-collective-norm-convergence}.  If $\beta>0$, the resolvent identity gives
\begin{equation}
 G_{n,\beta}
 =
 G_{n,\alpha}
 \bigl[I+(\beta-\alpha)G_{n,\alpha}\bigr]^{-1}.
 \label{eq:appf-resolvent-parameter-identity}
\end{equation}
The inverse is the bounded spectral multiplier $(x+\alpha)/(x+\beta)$ and is uniformly bounded by $\max\{1,\alpha/\beta\}$.  Norm convergence at $\alpha$, continuity of inversion on uniformly invertible operators, and \eqref{eq:appf-resolvent-parameter-identity} give norm convergence at $\beta$.
\end{proof}

\begin{lemma}[Rank stability of nearby orthogonal projections]
\label{lem:appf-projection-rank-stability}
Let $P$ and $Q$ be orthogonal projections on a Hilbert space.  If $\norm{P-Q}<1$, then the restrictions
\begin{equation}
 Q|_{\Ran P}:\Ran P\longrightarrow\Ran Q,
 \qquad
 P|_{\Ran Q}:\Ran Q\longrightarrow\Ran P
 \label{eq:appf-projection-restrictions}
\end{equation}
are injective.  Consequently, if either projection has finite rank, then both have the same rank.
\end{lemma}

\begin{proof}
If $x\in\Ran P$ and $Qx=0$, then
\begin{equation}
 \norm{x}=\norm{Px-Qx}\le\norm{P-Q}\norm{x}.
 \label{eq:appf-projection-injectivity}
\end{equation}
Since $\norm{P-Q}<1$, this forces $x=0$.  The same argument with $P$ and $Q$ interchanged proves injectivity of the second restriction.  If one range is finite dimensional, the two injections imply the two opposite dimension inequalities, hence equality.
\end{proof}

\begin{theorem}[Convergence of discrete eigenvalues and spectral multiplicities]
\label{thm:appf-eigenvalue-convergence}
Assume the hypotheses of Theorem~\ref{thm:appf-ambient-norm-resolvent}.  Then the resolvents of $H_n$ and $H$ are compact.  Enumerate the eigenvalues of each operator in nondecreasing order and with multiplicity, extending a finite list by the value $+\infty$ if the corresponding Hilbert space is finite dimensional:
\begin{equation}
 0\le\lambda_{n,1}\le\lambda_{n,2}\le\cdots,
 \qquad
 0\le\lambda_1\le\lambda_2\le\cdots.
 \label{eq:appf-eigenvalue-enumeration}
\end{equation}
For every fixed $k$,
\begin{equation}
 \lambda_{n,k}\longrightarrow\lambda_k.
 \label{eq:appf-eigenvalue-convergence}
\end{equation}
If $I\subset[0,\infty)$ is a bounded interval whose endpoints belong to the resolvent set of $H$, then
\begin{equation}
 \dim E_n(I)\cH_n=\dim E(I)\cH
 \label{eq:appf-spectral-multiplicity-convergence}
\end{equation}
for all sufficiently large $n$.
\end{theorem}

\begin{proof}
Collective compactness implies that each extended resolvent $\widetilde G_{n,\alpha}$ is compact, and Theorem~\ref{thm:appf-ambient-norm-resolvent} gives compactness of $\widetilde G_\alpha$.  Since $J_n$ and $J$ are isometries, $G_{n,\alpha}$ and $G_\alpha$ are compact on their physical Hilbert spaces.  Thus the associated nonnegative self-adjoint operators have compact resolvent.

The nonzero eigenvalues of $\widetilde G_{n,\alpha}$ and $\widetilde G_\alpha$, arranged in nonincreasing order and repeated according to multiplicity, are
\begin{equation}
 r_{n,k}=(\lambda_{n,k}+\alpha)^{-1},
 \qquad
 r_k=(\lambda_k+\alpha)^{-1},
 \label{eq:appf-resolvent-eigenvalues}
\end{equation}
with the convention $(+\infty+\alpha)^{-1}=0$.  The additional orthogonal complements of $J_n\cH_n$ and $J\cH$ contribute only zero eigenvalues to the extended resolvents.  For a compact positive self-adjoint operator $R$, the min-max formula
\begin{equation}
 r_k(R)=\inf_{\substack{L\subset\mathcal K\\\dim L=k-1}}
 \sup_{\substack{x\perp L\\\norm{x}=1}}\ip{x}{Rx}
 \label{eq:appf-compact-minmax}
\end{equation}
implies
\begin{equation}
 \abs{r_k(A)-r_k(B)}\le\norm{A-B}
 \label{eq:appf-eigenvalue-lipschitz}
\end{equation}
for compact positive self-adjoint $A$ and $B$.  Applying this estimate to the extended resolvents and using \eqref{eq:appf-ambient-norm-resolvent-convergence} gives $r_{n,k}\to r_k$.  Inverting the strictly decreasing continuous map $\lambda\mapsto(\lambda+\alpha)^{-1}$ on $[0,\infty]$ proves \eqref{eq:appf-eigenvalue-convergence}.

For the multiplicity assertion, let $I$ have endpoints in $\rho(H)$.  Under the same decreasing homeomorphism, $I$ corresponds to a compact interval $J\subset(0,\alpha^{-1}]$ whose endpoints are outside the spectrum of $G_\alpha$.  Choose a positively oriented contour $\Gamma$ enclosing $J\cap\spec(G_\alpha)$ and no other point of $\spec(G_\alpha)$.  Norm convergence of the extended resolvents implies that $\Gamma$ lies in the resolvent set of $\widetilde G_{n,\alpha}$ for all sufficiently large $n$ and that the Riesz projections
\begin{equation}
 \Pi_n=\frac{1}{2\pi i}\int_\Gamma(z-\widetilde G_{n,\alpha})^{-1}\,\dd z,
 \qquad
 \Pi=\frac{1}{2\pi i}\int_\Gamma(z-\widetilde G_\alpha)^{-1}\,\dd z
 \label{eq:appf-riesz-projections}
\end{equation}
converge in operator norm.  These are orthogonal projections because the enclosed spectral sets are real and the operators are self-adjoint.  For large $n$, $\norm{\Pi_n-\Pi}<1$, so Lemma~\ref{lem:appf-projection-rank-stability} gives $\operatorname{rank}\Pi_n=\operatorname{rank}\Pi$.  The ranges are precisely $J_nE_n(I)\cH_n$ and $JE(I)\cH$, respectively, and \eqref{eq:appf-spectral-multiplicity-convergence} follows.
\end{proof} 
The comparison system is canonical when the cutoff and limiting Hilbert spaces are completions of a common algebra of positive-time observables.  This construction is the form-theoretic interface between Euclidean correlation functions and spectral convergence \cite{r8,r9,r21}.

\begin{lemma}[Quotients of positive semidefinite forms]
\label{lem:appf-semidefinite-quotient}
Let $q$ be a positive semidefinite sesquilinear form on a complex vector space $\mathscr D$.  Then
\begin{equation}
 \abs{q(F,G)}^2\le q(F,F)q(G,G)
 \label{eq:appf-form-cauchy-schwarz}
\end{equation}
for all $F,G\in\mathscr D$.  Consequently, the null set
\begin{equation}
 \mathcal N_q=\{F\in\mathscr D:q(F,F)=0\}
 \label{eq:appf-form-null-set}
\end{equation}
is a vector subspace, $q(F,G)=0$ whenever $F\in\mathcal N_q$, and
\begin{equation}
 \ip{[F]}{[G]}_{q}=q(F,G)
 \label{eq:appf-quotient-inner-product}
\end{equation}
defines an inner product on $\mathscr D/\mathcal N_q$.
\end{lemma}

\begin{proof}
Fix $F,G\in\mathscr D$.  If $q(G,G)=0$, positivity of $q(F+zG,F+zG)$ for arbitrary $z\in\bbC$ forces $q(F,G)=0$: otherwise a suitable choice of the phase and magnitude of $z$ would make the linear term negative with arbitrarily large magnitude.  If $q(G,G)>0$, positivity with
\begin{equation}
 z=-\frac{q(G,F)}{q(G,G)}
 \label{eq:appf-cauchy-schwarz-minimizer}
\end{equation}
gives
\begin{equation}
 0\le q(F,F)-\frac{\abs{q(F,G)}^2}{q(G,G)},
 \label{eq:appf-cauchy-schwarz-discriminant}
\end{equation}
which is \eqref{eq:appf-form-cauchy-schwarz}.  If $F\in\mathcal N_q$, the inequality gives $q(F,G)=0$ for every $G$.  It follows immediately that $\mathcal N_q$ is a vector subspace and that \eqref{eq:appf-quotient-inner-product} is well defined and positive definite on the quotient.
\end{proof}

\begin{theorem}[Comparison system from convergent positive forms]
\label{thm:appf-os-comparison-system}
Let $\mathscr D_+$ be a complex vector space and let $q_n$ and $q$ be positive semidefinite sesquilinear forms on $\mathscr D_+$.  Assume
\begin{equation}
 q_n(F,G)\longrightarrow q(F,G)
 \qquad(F,G\in\mathscr D_+).
 \label{eq:appf-os-form-convergence}
\end{equation}
Let
\begin{equation}
 \mathcal N_n=\{F\in\mathscr D_+:q_n(F,F)=0\},
 \qquad
 \mathcal N=\{F\in\mathscr D_+:q(F,F)=0\},
 \label{eq:appf-os-null-spaces}
\end{equation}
and let $\cH_n$ and $\cH$ be the Hilbert completions of the corresponding quotients. Suppose that there exists one countable subset $S\subset\mathscr D_+$ such that, for each $p\in\{q\}\cup\{q_n:n\in\bbN\}$, every $F\in\mathscr D_+$ and every $\varepsilon>0$, some $G\in S$ satisfies $p(F-G,F-G)<\varepsilon^2$. The approximant may depend on $p$. Then
\begin{equation}
 \Phi_nF=[F]_n,
 \qquad
 \Phi F=[F]
 \label{eq:appf-os-comparison-maps}
\end{equation}
defines a Hilbert comparison system. Conversely, for these canonical maps the countability condition is necessary.
\end{theorem}

\begin{proof}
Lemma~\ref{lem:appf-semidefinite-quotient} shows that the stated null sets are linear subspaces and that the quotient inner products are well defined.  The quotient images are dense by construction. The image of $S$ is dense in each completion, so all these spaces are separable. Conversely, a dense subset of a separable metric space contains a countable dense subset, obtained by choosing one point in each basic open set that meets it. Apply this to each quotient image, lift the selected elements to $\mathscr D_+$ and take the countable union over all cutoffs and the limit. This gives the required $S$. Moreover,
\begin{equation}
 \ip{\Phi_nF}{\Phi_nG}_{\cH_n}=q_n(F,G),
 \qquad
 \ip{\Phi F}{\Phi G}_{\cH}=q(F,G).
 \label{eq:appf-os-quotient-inner-products}
\end{equation}
Thus \eqref{eq:appf-os-form-convergence} is precisely the core inner-product convergence \eqref{eq:appf-core-inner-products}.  Compatibility of the cutoff null spaces is not required; if $F\in\mathcal N$, then $\norm{[F]_n}^{2}=q_n(F,F)\to0$.
\end{proof}

\begin{theorem}[Mosco convergence from physical-time matrix elements]
\label{thm:appf-os-matrix-to-mosco}
In the setting of Theorem~\ref{thm:appf-os-comparison-system}, let $S_n(t)=e^{-tH_n}$ and $S(t)=e^{-tH}$ be self-adjoint contraction semigroups.  Assume that for every $F,G\in\mathscr D_+$ and every $t\ge0$,
\begin{equation}
 \ip{\Phi_nF}{S_n(t)\Phi_nG}_{\cH_n}
 \longrightarrow
 \ip{\Phi F}{S(t)\Phi G}_{\cH}.
 \label{eq:appf-os-time-matrix-elements}
\end{equation}
Then $S_n(t)$ converges strongly to $S(t)$ on every strongly convergent sequence for every $t>0$.  Consequently, the forms of $H_n$ converge to the form of $H$ in the generalized Mosco sense.
\end{theorem}

\begin{proof}
Fix $G\in\mathscr D_+$ and $t>0$.  Equation~\eqref{eq:appf-os-time-matrix-elements} shows that $S_n(t)\Phi_nG$ converges weakly to $S(t)\Phi G$.  Self-adjointness and the semigroup law give
\begin{align}
 \norm{S_n(t)\Phi_nG}_{\cH_n}^{2}
 &=
 \ip{\Phi_nG}{S_n(2t)\Phi_nG}_{\cH_n}
 \notag\\
 &\longrightarrow
 \ip{\Phi G}{S(2t)\Phi G}_{\cH}
 =
 \norm{S(t)\Phi G}_{\cH}^{2}.
 \label{eq:appf-os-core-semigroup-norms}
\end{align}
Proposition~\ref{prop:appf-strong-characterization} gives strong convergence on core vectors.

Let $u_n\to u$ strongly and choose $G_j\in\mathscr D_+$ with
\begin{equation}
 \Phi G_j\to u,
 \qquad
 \lim_{j\to\infty}\limsup_n
 \norm{u_n-\Phi_nG_j}=0.
 \label{eq:appf-os-core-approximation}
\end{equation}
Contractivity implies
\begin{equation}
 \norm{S_n(t)u_n-S_n(t)\Phi_nG_j}
 \le
 \norm{u_n-\Phi_nG_j},
 \label{eq:appf-os-contraction-extension}
\end{equation}
and the corresponding limiting estimate holds in $\cH$.  Taking first $n\to\infty$ and then $j\to\infty$ proves strong semigroup convergence.  Theorem~\ref{thm:appf-mosco-semigroup} then gives generalized Mosco convergence.
\end{proof}

\begin{corollary}[Vacuum compatibility from the unit observable]
\label{cor:appf-os-vacuum-compatibility}
Assume the hypotheses of Theorem~\ref{thm:appf-os-comparison-system}, including the common countable family of approximants. Let $\mathbf1\in\mathscr D_+$ satisfy
\begin{equation}
 q_n(\mathbf1,\mathbf1)=q(\mathbf1,\mathbf1)=1.
 \label{eq:appf-unit-normalization}
\end{equation}
Then
\begin{equation}
 \Omega_n=[\mathbf1]_n,
 \qquad
 \Omega=[\mathbf1]
 \label{eq:appf-os-vacua}
\end{equation}
defines a vacuum-compatible comparison system.
\end{corollary}

\begin{proof}
Lemma~\ref{lem:appf-core-strong} applied to $\mathbf1$ gives $\Omega_n\to\Omega$ strongly, and \eqref{eq:appf-unit-normalization} gives normalization.
\end{proof}

\begin{corollary}[Vacuum energy from Euclidean time invariance]
\label{cor:appf-os-vacuum-energy}
In the setting of Theorem~\ref{thm:appf-os-matrix-to-mosco}, suppose in addition that
\begin{equation}
 S_n(t)\Omega_n=\Omega_n
 \qquad(t\ge0,n\in\bbN).
 \label{eq:appf-cutoff-vacuum-invariance}
\end{equation}
Then $S(t)\Omega=\Omega$ for every $t\ge0$, and hence $\Omega\in\ker H$.
\end{corollary}

\begin{proof}
The strong convergence of $\Omega_n$ to $\Omega$ and Theorem~\ref{thm:appf-os-matrix-to-mosco} give
\begin{equation}
 S_n(t)\Omega_n\longrightarrow S(t)\Omega
 \label{eq:appf-vacuum-semigroup-limit}
\end{equation}
strongly.  The left-hand side equals $\Omega_n$ by \eqref{eq:appf-cutoff-vacuum-invariance} and therefore converges strongly to $\Omega$.  Thus $S(t)\Omega=\Omega$.  The spectral theorem then implies that the spectral measure of $\Omega$ is supported at $0$, equivalently $H\Omega=0$.
\end{proof}

\begin{theorem}[Abstract continuum-gap theorem from Euclidean data]
\label{thm:appf-abstract-continuum-gap}
Let $q_n$ and $q$ satisfy the hypotheses of Theorem~\ref{thm:appf-os-comparison-system}, let the physical-time matrix elements satisfy \eqref{eq:appf-os-time-matrix-elements}, and assume the unit normalization \eqref{eq:appf-unit-normalization}.  Suppose the corresponding cutoff Hamiltonian forms satisfy
\begin{equation}
 \cE_n(v)
 \ge
 m_n\norm{(I-P_n)v}_{\cH_n}^{2}
 -
 \varepsilon_n\norm{v}_{\cH_n}^{2},
 \label{eq:appf-os-cutoff-gap}
\end{equation}
where
\begin{equation}
 \liminf_{n\to\infty}m_n=m_*>0,
 \qquad
 \varepsilon_n\to0,
 \qquad
 \cE_n(\Omega_n)=0.
 \label{eq:appf-os-gap-limits}
\end{equation}
Then the limiting Hamiltonian $H$ has a unique vacuum and
\begin{equation}
 \spec(H)\subset\{0\}\cup[m_*,\infty).
 \label{eq:appf-os-continuum-gap}
\end{equation}
For every $u,v\perp\Omega$,
\begin{equation}
 \abs{\ip{u}{e^{-tH}v}}
 \le
 e^{-m_*t}\norm{u}\norm{v}
 \qquad(t\ge0).
 \label{eq:appf-os-continuum-clustering}
\end{equation}
\end{theorem}

\begin{proof}
Theorem~\ref{thm:appf-os-matrix-to-mosco} gives generalized Mosco convergence.  Corollary~\ref{cor:appf-os-vacuum-compatibility} gives convergence of the normalized vacuum vectors and projections.  Theorem~\ref{thm:appf-gap-transfer-defect} gives the unique vacuum and the spectral inclusion \eqref{eq:appf-os-continuum-gap}.  The semigroup estimate \eqref{eq:appf-os-continuum-clustering} follows from Corollary~\ref{cor:appf-gap-functional-bounds} and the Cauchy-Schwarz inequality.
\end{proof}

Theorem~\ref{thm:appf-abstract-continuum-gap} is an abstract implication.  In an application to four-dimensional Yang-Mills theory, its hypotheses require two independent model-dependent inputs: convergence of physical-time Osterwalder-Schrader matrix elements on a common gauge-invariant observable core, and a cutoff-uniform coercivity estimate in physical units.  The present appendix proves that these inputs are sufficient to produce a continuum Hamiltonian gap and that no additional compact-resolvent assumption or convergence of selected finite-volume eigenvalues is required.

\clearpage\begingroup
\section*{Index of results and equations}
\bookmark[level=1,dest=proof.rev.locations]{Index of results and equations}
\hypertarget{proof.rev.locations}{}
\begingroup\raggedright\small Results are grouped by subject. Superscripts give page numbers, and parentheses indicate equations. The finite-cutoff multiscale decomposition and the strong-coupling area-plus-perimeter estimate are given in \hyperref[thm:positive-frd]{Theorem~\ref*{thm:positive-frd}} and \hyperref[thm:ch5-area-law]{Theorem~\ref*{thm:ch5-area-law}} respectively.

\par\addvspace{.7\baselineskip}\needspace{3\baselineskip}\noindent\textbf{The conditional theorem and spectral criteria}\par\nobreak\smallskip\noindent
\mbox{\sref{theorem.2.5}{S2.5}\,\textsuperscript{\pageref*{proof.folio:theorem.2.5}}},\penalty0\hskip.38em plus.12em minus.2em\relax \mbox{\sref{proposition.2.6}{S2.6}\,\textsuperscript{\pageref*{proof.folio:proposition.2.6}}},\penalty0\hskip.38em plus.12em minus.2em\relax \mbox{\sref{corollary.2.8}{S2.8}\,\textsuperscript{\pageref*{proof.folio:corollary.2.8}}},\penalty0\hskip.38em plus.12em minus.2em\relax \mbox{\sref{lemma.2.9}{S2.9}\,\textsuperscript{\pageref*{proof.folio:lemma.2.9}}},\penalty0\hskip.38em plus.12em minus.2em\relax \mbox{\sref{theorem.2.12}{S2.12}\,\textsuperscript{\pageref*{proof.folio:theorem.2.12}}},\penalty0\hskip.38em plus.12em minus.2em\relax \mbox{\sref{definition.2.13}{S2.13}\,\textsuperscript{\pageref*{proof.folio:definition.2.13}}},\penalty0\hskip.38em plus.12em minus.2em\relax \mbox{\sref{proposition.2.14}{S2.14}\,\textsuperscript{\pageref*{proof.folio:proposition.2.14}}},\penalty0\hskip.38em plus.12em minus.2em\relax \mbox{\sref{lemma.2.18}{S2.18}\,\textsuperscript{\pageref*{proof.folio:lemma.2.18}}},\penalty0\hskip.38em plus.12em minus.2em\relax \mbox{\sref{definition.2.19}{S2.19}\,\textsuperscript{\pageref*{proof.folio:definition.2.19}}},\penalty0\hskip.38em plus.12em minus.2em\relax \mbox{\sref{hypothesis.2.22}{S2.22}\,\textsuperscript{\pageref*{proof.folio:hypothesis.2.22}}},\penalty0\hskip.38em plus.12em minus.2em\relax \mbox{\sref{hypothesis.2.23}{S2.23}\,\textsuperscript{\pageref*{proof.folio:hypothesis.2.23}}},\penalty0\hskip.38em plus.12em minus.2em\relax \mbox{\sref{hypothesis.2.24}{S2.24}\,\textsuperscript{\pageref*{proof.folio:hypothesis.2.24}}},\penalty0\hskip.38em plus.12em minus.2em\relax \mbox{\sref{lemma.2.25}{S2.25}\,\textsuperscript{\pageref*{proof.folio:lemma.2.25}}},\penalty0\hskip.38em plus.12em minus.2em\relax \mbox{\sref{hypothesis.2.26}{S2.26}\,\textsuperscript{\pageref*{proof.folio:hypothesis.2.26}}},\penalty0\hskip.38em plus.12em minus.2em\relax \mbox{\sref{hypothesis.2.27}{S2.27}\,\textsuperscript{\pageref*{proof.folio:hypothesis.2.27}}},\penalty0\hskip.38em plus.12em minus.2em\relax \mbox{\sref{hypothesis.2.28}{S2.28}\,\textsuperscript{\pageref*{proof.folio:hypothesis.2.28}}},\penalty0\hskip.38em plus.12em minus.2em\relax \mbox{\sref{definition.2.29}{S2.29}\,\textsuperscript{\pageref*{proof.folio:definition.2.29}}},\penalty0\hskip.38em plus.12em minus.2em\relax \mbox{\sref{theorem.2.30}{S2.30}\,\textsuperscript{\pageref*{proof.folio:theorem.2.30}}},\penalty0\hskip.38em plus.12em minus.2em\relax \mbox{\sref{theorem.2.32}{S2.32}\,\textsuperscript{\pageref*{proof.folio:theorem.2.32}}},\penalty0\hskip.38em plus.12em minus.2em\relax \mbox{\sref{corollary.2.33}{S2.33}\,\textsuperscript{\pageref*{proof.folio:corollary.2.33}}}.
\par\nobreak\noindent Equations\quad \mbox{\sref{equation.2.51}{(S2.51)}\,\textsuperscript{\pageref*{proof.folio:equation.2.51}}},\penalty0\hskip.38em plus.12em minus.2em\relax \mbox{\sref{equation.2.53}{(S2.53)}\,\textsuperscript{\pageref*{proof.folio:equation.2.53}}}.

\par\addvspace{.7\baselineskip}\needspace{3\baselineskip}\noindent\textbf{The finite-cutoff transfer operator}\par\nobreak\smallskip\noindent
\mbox{\sref{theorem.3.7}{S3.7}\,\textsuperscript{\pageref*{proof.folio:theorem.3.7}}},\penalty0\hskip.38em plus.12em minus.2em\relax \mbox{\sref{theorem.3.12}{S3.12}\,\textsuperscript{\pageref*{proof.folio:theorem.3.12}}},\penalty0\hskip.38em plus.12em minus.2em\relax \mbox{\sref{theorem.3.13}{S3.13}\,\textsuperscript{\pageref*{proof.folio:theorem.3.13}}},\penalty0\hskip.38em plus.12em minus.2em\relax \mbox{\sref{definition.3.14}{S3.14}\,\textsuperscript{\pageref*{proof.folio:definition.3.14}}},\penalty0\hskip.38em plus.12em minus.2em\relax \mbox{\sref{theorem.3.19}{S3.19}\,\textsuperscript{\pageref*{proof.folio:theorem.3.19}}},\penalty0\hskip.38em plus.12em minus.2em\relax \mbox{\sref{theorem.3.22}{S3.22}\,\textsuperscript{\pageref*{proof.folio:theorem.3.22}}},\penalty0\hskip.38em plus.12em minus.2em\relax \mbox{\sref{lemma.3.25}{S3.25}\,\textsuperscript{\pageref*{proof.folio:lemma.3.25}}},\penalty0\hskip.38em plus.12em minus.2em\relax \mbox{\sref{corollary.3.27}{S3.27}\,\textsuperscript{\pageref*{proof.folio:corollary.3.27}}}.
\par\nobreak\noindent Equations\quad \mbox{\sref{equation.3.101}{(S3.101)}\,\textsuperscript{\pageref*{proof.folio:equation.3.101}}}.

\par\addvspace{.7\baselineskip}\needspace{3\baselineskip}\noindent\textbf{Comparison on the gauge-orbit space}\par\nobreak\smallskip\noindent
\mbox{\sref{theorem.4.33}{S4.33}\,\textsuperscript{\pageref*{proof.folio:theorem.4.33}}},\penalty0\hskip.38em plus.12em minus.2em\relax \mbox{\sref{theorem.4.34}{S4.34}\,\textsuperscript{\pageref*{proof.folio:theorem.4.34}}}.
\par\nobreak\noindent Equations\quad \mbox{\sref{equation.4.113}{(S4.113)}\,\textsuperscript{\pageref*{proof.folio:equation.4.113}}},\penalty0\hskip.38em plus.12em minus.2em\relax \mbox{\sref{equation.4.114}{(S4.114)}\,\textsuperscript{\pageref*{proof.folio:equation.4.114}}},\penalty0\hskip.38em plus.12em minus.2em\relax \mbox{\sref{equation.4.116}{(S4.116)}\,\textsuperscript{\pageref*{proof.folio:equation.4.116}}},\penalty0\hskip.38em plus.12em minus.2em\relax \mbox{\sref{equation.4.117}{(S4.117)}\,\textsuperscript{\pageref*{proof.folio:equation.4.117}}}.

\par\addvspace{.7\baselineskip}\needspace{3\baselineskip}\noindent\textbf{The fixed-spacing strong-coupling regime}\par\nobreak\smallskip\noindent
\mbox{\sref{section.6}{S6}\,\textsuperscript{\pageref*{proof.folio:section.6}}},\penalty0\hskip.38em plus.12em minus.2em\relax \mbox{\sref{theorem.6.24}{S6.24}\,\textsuperscript{\pageref*{proof.folio:theorem.6.24}}},\penalty0\hskip.38em plus.12em minus.2em\relax \mbox{\sref{corollary.6.25}{S6.25}\,\textsuperscript{\pageref*{proof.folio:corollary.6.25}}},\penalty0\hskip.38em plus.12em minus.2em\relax \mbox{\sref{lemma.6.30}{S6.30}\,\textsuperscript{\pageref*{proof.folio:lemma.6.30}}},\penalty0\hskip.38em plus.12em minus.2em\relax \mbox{\sref{theorem.6.31}{S6.31}\,\textsuperscript{\pageref*{proof.folio:theorem.6.31}}},\penalty0\hskip.38em plus.12em minus.2em\relax \mbox{\sref{corollary.6.33}{S6.33}\,\textsuperscript{\pageref*{proof.folio:corollary.6.33}}}.
\par\nobreak\noindent Equations\quad \mbox{\sref{equation.6.94}{(S6.94)}\,\textsuperscript{\pageref*{proof.folio:equation.6.94}}}.

\par\addvspace{.7\baselineskip}\needspace{3\baselineskip}\noindent\textbf{Exact blocking and transfer comparison}\par\nobreak\smallskip\noindent
\mbox{\sref{section.7}{S7}\,\textsuperscript{\pageref*{proof.folio:section.7}}},\penalty0\hskip.38em plus.12em minus.2em\relax \mbox{\sref{theorem.7.11}{S7.11}\,\textsuperscript{\pageref*{proof.folio:theorem.7.11}}},\penalty0\hskip.38em plus.12em minus.2em\relax \mbox{\sref{theorem.7.20}{S7.20}\,\textsuperscript{\pageref*{proof.folio:theorem.7.20}}},\penalty0\hskip.38em plus.12em minus.2em\relax \mbox{\sref{theorem.7.21}{S7.21}\,\textsuperscript{\pageref*{proof.folio:theorem.7.21}}},\penalty0\hskip.38em plus.12em minus.2em\relax \mbox{\sref{theorem.7.24}{S7.24}\,\textsuperscript{\pageref*{proof.folio:theorem.7.24}}},\penalty0\hskip.38em plus.12em minus.2em\relax \mbox{\sref{proposition.7.25}{S7.25}\,\textsuperscript{\pageref*{proof.folio:proposition.7.25}}},\penalty0\hskip.38em plus.12em minus.2em\relax \mbox{\sref{theorem.7.29}{S7.29}\,\textsuperscript{\pageref*{proof.folio:theorem.7.29}}},\penalty0\hskip.38em plus.12em minus.2em\relax \mbox{\sref{corollary.7.30}{S7.30}\,\textsuperscript{\pageref*{proof.folio:corollary.7.30}}},\penalty0\hskip.38em plus.12em minus.2em\relax \mbox{\sref{lemma.7.31}{S7.31}\,\textsuperscript{\pageref*{proof.folio:lemma.7.31}}},\penalty0\hskip.38em plus.12em minus.2em\relax \mbox{\sref{lemma.7.32}{S7.32}\,\textsuperscript{\pageref*{proof.folio:lemma.7.32}}},\penalty0\hskip.38em plus.12em minus.2em\relax \mbox{\sref{theorem.7.45}{S7.45}\,\textsuperscript{\pageref*{proof.folio:theorem.7.45}}},\penalty0\hskip.38em plus.12em minus.2em\relax \mbox{\sref{theorem.7.46}{S7.46}\,\textsuperscript{\pageref*{proof.folio:theorem.7.46}}}.
\par\nobreak\noindent Equations\quad \mbox{\sref{equation.7.91}{(S7.91)}\,\textsuperscript{\pageref*{proof.folio:equation.7.91}}}.

\par\addvspace{.7\baselineskip}\needspace{3\baselineskip}\noindent\textbf{The effective interaction and reverse estimates}\par\nobreak\smallskip\noindent
\mbox{\sref{theorem.8.12}{S8.12}\,\textsuperscript{\pageref*{proof.folio:theorem.8.12}}},\penalty0\hskip.38em plus.12em minus.2em\relax \mbox{\sref{hypothesis.8.13}{S8.13}\,\textsuperscript{\pageref*{proof.folio:hypothesis.8.13}}},\penalty0\hskip.38em plus.12em minus.2em\relax \mbox{\sref{theorem.8.17}{S8.17}\,\textsuperscript{\pageref*{proof.folio:theorem.8.17}}},\penalty0\hskip.38em plus.12em minus.2em\relax \mbox{\sref{hypothesis.8.19}{S8.19}\,\textsuperscript{\pageref*{proof.folio:hypothesis.8.19}}},\penalty0\hskip.38em plus.12em minus.2em\relax \mbox{\sref{hypothesis.8.23}{S8.23}\,\textsuperscript{\pageref*{proof.folio:hypothesis.8.23}}},\penalty0\hskip.38em plus.12em minus.2em\relax \mbox{\sref{hypothesis.8.33}{S8.33}\,\textsuperscript{\pageref*{proof.folio:hypothesis.8.33}}},\penalty0\hskip.38em plus.12em minus.2em\relax \mbox{\sref{hypothesis.8.34}{S8.34}\,\textsuperscript{\pageref*{proof.folio:hypothesis.8.34}}},\penalty0\hskip.38em plus.12em minus.2em\relax \mbox{\sref{hypothesis.8.35}{S8.35}\,\textsuperscript{\pageref*{proof.folio:hypothesis.8.35}}},\penalty0\hskip.38em plus.12em minus.2em\relax \mbox{\sref{theorem.8.38}{S8.38}\,\textsuperscript{\pageref*{proof.folio:theorem.8.38}}}.
\par\nobreak\noindent Equations\quad \mbox{\sref{equation.8.115}{(S8.115)}\,\textsuperscript{\pageref*{proof.folio:equation.8.115}}},\penalty0\hskip.38em plus.12em minus.2em\relax \mbox{\sref{equation.8.119}{(S8.119)}\,\textsuperscript{\pageref*{proof.folio:equation.8.119}}},\penalty0\hskip.38em plus.12em minus.2em\relax \mbox{\sref{equation.8.120}{(S8.120)}\,\textsuperscript{\pageref*{proof.folio:equation.8.120}}},\penalty0\hskip.38em plus.12em minus.2em\relax \mbox{\sref{equation.8.122}{(S8.122)}\,\textsuperscript{\pageref*{proof.folio:equation.8.122}}},\penalty0\hskip.38em plus.12em minus.2em\relax \mbox{\sref{equation.8.124}{(S8.124)}\,\textsuperscript{\pageref*{proof.folio:equation.8.124}}}.

\par\addvspace{.7\baselineskip}\needspace{3\baselineskip}\noindent\textbf{The ultraviolet trajectory}\par\nobreak\smallskip\noindent
\mbox{\sref{theorem.9.21}{S9.21}\,\textsuperscript{\pageref*{proof.folio:theorem.9.21}}},\penalty0\hskip.38em plus.12em minus.2em\relax \mbox{\sref{corollary.9.24}{S9.24}\,\textsuperscript{\pageref*{proof.folio:corollary.9.24}}},\penalty0\hskip.38em plus.12em minus.2em\relax \mbox{\sref{hypothesis.9.25}{S9.25}\,\textsuperscript{\pageref*{proof.folio:hypothesis.9.25}}},\penalty0\hskip.38em plus.12em minus.2em\relax \mbox{\sref{hypothesis.9.26}{S9.26}\,\textsuperscript{\pageref*{proof.folio:hypothesis.9.26}}},\penalty0\hskip.38em plus.12em minus.2em\relax \mbox{\sref{lemma.9.27}{S9.27}\,\textsuperscript{\pageref*{proof.folio:lemma.9.27}}},\penalty0\hskip.38em plus.12em minus.2em\relax \mbox{\sref{hypothesis.9.28}{S9.28}\,\textsuperscript{\pageref*{proof.folio:hypothesis.9.28}}},\penalty0\hskip.38em plus.12em minus.2em\relax \mbox{\sref{theorem.9.30}{S9.30}\,\textsuperscript{\pageref*{proof.folio:theorem.9.30}}},\penalty0\hskip.38em plus.12em minus.2em\relax \mbox{\sref{hypothesis.9.31}{S9.31}\,\textsuperscript{\pageref*{proof.folio:hypothesis.9.31}}},\penalty0\hskip.38em plus.12em minus.2em\relax \mbox{\sref{hypothesis.9.32}{S9.32}\,\textsuperscript{\pageref*{proof.folio:hypothesis.9.32}}},\penalty0\hskip.38em plus.12em minus.2em\relax \mbox{\sref{theorem.9.33}{S9.33}\,\textsuperscript{\pageref*{proof.folio:theorem.9.33}}}.
\par\nobreak\noindent Equations\quad \mbox{\sref{equation.9.144}{(S9.144)}\,\textsuperscript{\pageref*{proof.folio:equation.9.144}}},\penalty0\hskip.38em plus.12em minus.2em\relax \mbox{\sref{equation.9.148}{(S9.148)}\,\textsuperscript{\pageref*{proof.folio:equation.9.148}}},\penalty0\hskip.38em plus.12em minus.2em\relax \mbox{\sref{equation.9.152}{(S9.152)}\,\textsuperscript{\pageref*{proof.folio:equation.9.152}}}.

\par\addvspace{.7\baselineskip}\needspace{3\baselineskip}\noindent\textbf{The matching scale}\par\nobreak\smallskip\noindent
\mbox{\sref{proposition.10.2}{S10.2}\,\textsuperscript{\pageref*{proof.folio:proposition.10.2}}},\penalty0\hskip.38em plus.12em minus.2em\relax \mbox{\sref{definition.10.3}{S10.3}\,\textsuperscript{\pageref*{proof.folio:definition.10.3}}},\penalty0\hskip.38em plus.12em minus.2em\relax \mbox{\sref{lemma.10.4}{S10.4}\,\textsuperscript{\pageref*{proof.folio:lemma.10.4}}},\penalty0\hskip.38em plus.12em minus.2em\relax \mbox{\sref{theorem.10.5}{S10.5}\,\textsuperscript{\pageref*{proof.folio:theorem.10.5}}},\penalty0\hskip.38em plus.12em minus.2em\relax \mbox{\sref{hypothesis.10.10}{S10.10}\,\textsuperscript{\pageref*{proof.folio:hypothesis.10.10}}},\penalty0\hskip.38em plus.12em minus.2em\relax \mbox{\sref{theorem.10.11}{S10.11}\,\textsuperscript{\pageref*{proof.folio:theorem.10.11}}},\penalty0\hskip.38em plus.12em minus.2em\relax \mbox{\sref{theorem.10.14}{S10.14}\,\textsuperscript{\pageref*{proof.folio:theorem.10.14}}},\penalty0\hskip.38em plus.12em minus.2em\relax \mbox{\sref{theorem.10.17}{S10.17}\,\textsuperscript{\pageref*{proof.folio:theorem.10.17}}},\penalty0\hskip.38em plus.12em minus.2em\relax \mbox{\sref{hypothesis.10.18}{S10.18}\,\textsuperscript{\pageref*{proof.folio:hypothesis.10.18}}},\penalty0\hskip.38em plus.12em minus.2em\relax \mbox{\sref{corollary.10.19}{S10.19}\,\textsuperscript{\pageref*{proof.folio:corollary.10.19}}},\penalty0\hskip.38em plus.12em minus.2em\relax \mbox{\sref{theorem.10.20}{S10.20}\,\textsuperscript{\pageref*{proof.folio:theorem.10.20}}},\penalty0\hskip.38em plus.12em minus.2em\relax \mbox{\sref{theorem.10.21}{S10.21}\,\textsuperscript{\pageref*{proof.folio:theorem.10.21}}},\penalty0\hskip.38em plus.12em minus.2em\relax \mbox{\sref{theorem.10.22}{S10.22}\,\textsuperscript{\pageref*{proof.folio:theorem.10.22}}},\penalty0\hskip.38em plus.12em minus.2em\relax \mbox{\sref{hypothesis.10.23}{S10.23}\,\textsuperscript{\pageref*{proof.folio:hypothesis.10.23}}},\penalty0\hskip.38em plus.12em minus.2em\relax \mbox{\sref{hypothesis.10.27}{S10.27}\,\textsuperscript{\pageref*{proof.folio:hypothesis.10.27}}},\penalty0\hskip.38em plus.12em minus.2em\relax \mbox{\sref{remark.10.28}{S10.28}\,\textsuperscript{\pageref*{proof.folio:remark.10.28}}},\penalty0\hskip.38em plus.12em minus.2em\relax \mbox{\sref{corollary.10.29}{S10.29}\,\textsuperscript{\pageref*{proof.folio:corollary.10.29}}},\penalty0\hskip.38em plus.12em minus.2em\relax \mbox{\sref{lemma.10.30}{S10.30}\,\textsuperscript{\pageref*{proof.folio:lemma.10.30}}},\penalty0\hskip.38em plus.12em minus.2em\relax \mbox{\sref{definition.10.31}{S10.31}\,\textsuperscript{\pageref*{proof.folio:definition.10.31}}},\penalty0\hskip.38em plus.12em minus.2em\relax \mbox{\sref{lemma.10.32}{S10.32}\,\textsuperscript{\pageref*{proof.folio:lemma.10.32}}},\penalty0\hskip.38em plus.12em minus.2em\relax \mbox{\sref{hypothesis.10.33}{S10.33}\,\textsuperscript{\pageref*{proof.folio:hypothesis.10.33}}},\penalty0\hskip.38em plus.12em minus.2em\relax \mbox{\sref{theorem.10.35}{S10.35}\,\textsuperscript{\pageref*{proof.folio:theorem.10.35}}}.
\par\nobreak\noindent Equations\quad \mbox{\sref{equation.10.22}{(S10.22)}\,\textsuperscript{\pageref*{proof.folio:equation.10.22}}},\penalty0\hskip.38em plus.12em minus.2em\relax \mbox{\sref{equation.10.62}{(S10.62)}\,\textsuperscript{\pageref*{proof.folio:equation.10.62}}},\penalty0\hskip.38em plus.12em minus.2em\relax \mbox{\sref{equation.10.71}{(S10.71)}\,\textsuperscript{\pageref*{proof.folio:equation.10.71}}},\penalty0\hskip.38em plus.12em minus.2em\relax \mbox{\sref{equation.10.73}{(S10.73)}\,\textsuperscript{\pageref*{proof.folio:equation.10.73}}},\penalty0\hskip.38em plus.12em minus.2em\relax \mbox{\sref{equation.10.80}{(S10.80)}\,\textsuperscript{\pageref*{proof.folio:equation.10.80}}},\penalty0\hskip.38em plus.12em minus.2em\relax \mbox{\sref{equation.10.81}{(S10.81)}\,\textsuperscript{\pageref*{proof.folio:equation.10.81}}},\penalty0\hskip.38em plus.12em minus.2em\relax \mbox{\sref{equation.10.84}{(S10.84)}\,\textsuperscript{\pageref*{proof.folio:equation.10.84}}},\penalty0\hskip.38em plus.12em minus.2em\relax \mbox{\sref{equation.10.87}{(S10.87)}\,\textsuperscript{\pageref*{proof.folio:equation.10.87}}},\penalty0\hskip.38em plus.12em minus.2em\relax \mbox{\sref{equation.10.92}{(S10.92)}\,\textsuperscript{\pageref*{proof.folio:equation.10.92}}},\penalty0\hskip.38em plus.12em minus.2em\relax \mbox{\sref{equation.10.95}{(S10.95)}\,\textsuperscript{\pageref*{proof.folio:equation.10.95}}},\penalty0\hskip.38em plus.12em minus.2em\relax \mbox{\sref{equation.10.102}{(S10.102)}\,\textsuperscript{\pageref*{proof.folio:equation.10.102}}},\penalty0\hskip.38em plus.12em minus.2em\relax \mbox{\sref{equation.10.103}{(S10.103)}\,\textsuperscript{\pageref*{proof.folio:equation.10.103}}},\penalty0\hskip.38em plus.12em minus.2em\relax \mbox{\sref{equation.10.108}{(S10.108)}\,\textsuperscript{\pageref*{proof.folio:equation.10.108}}},\penalty0\hskip.38em plus.12em minus.2em\relax \mbox{\sref{equation.10.125}{(S10.125)}\,\textsuperscript{\pageref*{proof.folio:equation.10.125}}}.

\par\addvspace{.7\baselineskip}\needspace{3\baselineskip}\noindent\textbf{Euclidean states and local data}\par\nobreak\smallskip\noindent
\mbox{\sref{section.11}{S11}\,\textsuperscript{\pageref*{proof.folio:section.11}}},\penalty0\hskip.38em plus.12em minus.2em\relax \mbox{\sref{hypothesis.11.8}{S11.8}\,\textsuperscript{\pageref*{proof.folio:hypothesis.11.8}}},\penalty0\hskip.38em plus.12em minus.2em\relax \mbox{\sref{theorem.11.9}{S11.9}\,\textsuperscript{\pageref*{proof.folio:theorem.11.9}}},\penalty0\hskip.38em plus.12em minus.2em\relax \mbox{\sref{hypothesis.11.12}{S11.12}\,\textsuperscript{\pageref*{proof.folio:hypothesis.11.12}}},\penalty0\hskip.38em plus.12em minus.2em\relax \mbox{\sref{hypothesis.11.20}{S11.20}\,\textsuperscript{\pageref*{proof.folio:hypothesis.11.20}}},\penalty0\hskip.38em plus.12em minus.2em\relax \mbox{\sref{theorem.11.23}{S11.23}\,\textsuperscript{\pageref*{proof.folio:theorem.11.23}}},\penalty0\hskip.38em plus.12em minus.2em\relax \mbox{\sref{hypothesis.11.24}{S11.24}\,\textsuperscript{\pageref*{proof.folio:hypothesis.11.24}}},\penalty0\hskip.38em plus.12em minus.2em\relax \mbox{\sref{proposition.11.25}{S11.25}\,\textsuperscript{\pageref*{proof.folio:proposition.11.25}}},\penalty0\hskip.38em plus.12em minus.2em\relax \mbox{\sref{theorem.11.26}{S11.26}\,\textsuperscript{\pageref*{proof.folio:theorem.11.26}}},\penalty0\hskip.38em plus.12em minus.2em\relax \mbox{\sref{hypothesis.11.35}{S11.35}\,\textsuperscript{\pageref*{proof.folio:hypothesis.11.35}}},\penalty0\hskip.38em plus.12em minus.2em\relax \mbox{\sref{theorem.11.39}{S11.39}\,\textsuperscript{\pageref*{proof.folio:theorem.11.39}}},\penalty0\hskip.38em plus.12em minus.2em\relax \mbox{\sref{corollary.11.40}{S11.40}\,\textsuperscript{\pageref*{proof.folio:corollary.11.40}}},\penalty0\hskip.38em plus.12em minus.2em\relax \mbox{\sref{hypothesis.11.43}{S11.43}\,\textsuperscript{\pageref*{proof.folio:hypothesis.11.43}}},\penalty0\hskip.38em plus.12em minus.2em\relax \mbox{\sref{theorem.11.44}{S11.44}\,\textsuperscript{\pageref*{proof.folio:theorem.11.44}}},\penalty0\hskip.38em plus.12em minus.2em\relax \mbox{\sref{theorem.11.45}{S11.45}\,\textsuperscript{\pageref*{proof.folio:theorem.11.45}}}.
\par\nobreak\noindent Equations\quad \mbox{\sref{equation.11.92}{(S11.92)}\,\textsuperscript{\pageref*{proof.folio:equation.11.92}}}.

\par\addvspace{.7\baselineskip}\needspace{3\baselineskip}\noindent\textbf{Convergence of spectra}\par\nobreak\smallskip\noindent
\mbox{\sref{definition.12.1}{S12.1}\,\textsuperscript{\pageref*{proof.folio:definition.12.1}}},\penalty0\hskip.38em plus.12em minus.2em\relax \mbox{\sref{definition.12.2}{S12.2}\,\textsuperscript{\pageref*{proof.folio:definition.12.2}}},\penalty0\hskip.38em plus.12em minus.2em\relax \mbox{\sref{proposition.12.5}{S12.5}\,\textsuperscript{\pageref*{proof.folio:proposition.12.5}}},\penalty0\hskip.38em plus.12em minus.2em\relax \mbox{\sref{definition.12.9}{S12.9}\,\textsuperscript{\pageref*{proof.folio:definition.12.9}}},\penalty0\hskip.38em plus.12em minus.2em\relax \mbox{\sref{theorem.12.15}{S12.15}\,\textsuperscript{\pageref*{proof.folio:theorem.12.15}}},\penalty0\hskip.38em plus.12em minus.2em\relax \mbox{\sref{theorem.12.18}{S12.18}\,\textsuperscript{\pageref*{proof.folio:theorem.12.18}}},\penalty0\hskip.38em plus.12em minus.2em\relax \mbox{\sref{corollary.12.26}{S12.26}\,\textsuperscript{\pageref*{proof.folio:corollary.12.26}}},\penalty0\hskip.38em plus.12em minus.2em\relax \mbox{\sref{definition.12.29}{S12.29}\,\textsuperscript{\pageref*{proof.folio:definition.12.29}}},\penalty0\hskip.38em plus.12em minus.2em\relax \mbox{\sref{proposition.12.30}{S12.30}\,\textsuperscript{\pageref*{proof.folio:proposition.12.30}}},\penalty0\hskip.38em plus.12em minus.2em\relax \mbox{\sref{proposition.12.31}{S12.31}\,\textsuperscript{\pageref*{proof.folio:proposition.12.31}}},\penalty0\hskip.38em plus.12em minus.2em\relax \mbox{\sref{theorem.12.32}{S12.32}\,\textsuperscript{\pageref*{proof.folio:theorem.12.32}}},\penalty0\hskip.38em plus.12em minus.2em\relax \mbox{\sref{theorem.12.34}{S12.34}\,\textsuperscript{\pageref*{proof.folio:theorem.12.34}}},\penalty0\hskip.38em plus.12em minus.2em\relax \mbox{\sref{theorem.12.35}{S12.35}\,\textsuperscript{\pageref*{proof.folio:theorem.12.35}}},\penalty0\hskip.38em plus.12em minus.2em\relax \mbox{\sref{hypothesis.12.37}{S12.37}\,\textsuperscript{\pageref*{proof.folio:hypothesis.12.37}}},\penalty0\hskip.38em plus.12em minus.2em\relax \mbox{\sref{hypothesis.12.38}{S12.38}\,\textsuperscript{\pageref*{proof.folio:hypothesis.12.38}}},\penalty0\hskip.38em plus.12em minus.2em\relax \mbox{\sref{theorem.12.39}{S12.39}\,\textsuperscript{\pageref*{proof.folio:theorem.12.39}}}.
\par\nobreak\noindent Equations\quad \mbox{\sref{equation.12.98}{(S12.98)}\,\textsuperscript{\pageref*{proof.folio:equation.12.98}}},\penalty0\hskip.38em plus.12em minus.2em\relax \mbox{\sref{equation.12.108}{(S12.108)}\,\textsuperscript{\pageref*{proof.folio:equation.12.108}}}.

\par\addvspace{.7\baselineskip}\needspace{3\baselineskip}\noindent\textbf{Reconstruction and physical time}\par\nobreak\smallskip\noindent
\mbox{\sref{definition.13.4}{S13.4}\,\textsuperscript{\pageref*{proof.folio:definition.13.4}}},\penalty0\hskip.38em plus.12em minus.2em\relax \mbox{\sref{definition.13.6}{S13.6}\,\textsuperscript{\pageref*{proof.folio:definition.13.6}}},\penalty0\hskip.38em plus.12em minus.2em\relax \mbox{\sref{theorem.13.7}{S13.7}\,\textsuperscript{\pageref*{proof.folio:theorem.13.7}}},\penalty0\hskip.38em plus.12em minus.2em\relax \mbox{\sref{theorem.13.13}{S13.13}\,\textsuperscript{\pageref*{proof.folio:theorem.13.13}}},\penalty0\hskip.38em plus.12em minus.2em\relax \mbox{\sref{hypothesis.13.29}{S13.29}\,\textsuperscript{\pageref*{proof.folio:hypothesis.13.29}}},\penalty0\hskip.38em plus.12em minus.2em\relax \mbox{\sref{theorem.13.30}{S13.30}\,\textsuperscript{\pageref*{proof.folio:theorem.13.30}}},\penalty0\hskip.38em plus.12em minus.2em\relax \mbox{\sref{theorem.13.31}{S13.31}\,\textsuperscript{\pageref*{proof.folio:theorem.13.31}}},\penalty0\hskip.38em plus.12em minus.2em\relax \mbox{\sref{theorem.13.32}{S13.32}\,\textsuperscript{\pageref*{proof.folio:theorem.13.32}}},\penalty0\hskip.38em plus.12em minus.2em\relax \mbox{\sref{corollary.13.33}{S13.33}\,\textsuperscript{\pageref*{proof.folio:corollary.13.33}}},\penalty0\hskip.38em plus.12em minus.2em\relax \mbox{\sref{proposition.13.35}{S13.35}\,\textsuperscript{\pageref*{proof.folio:proposition.13.35}}},\penalty0\hskip.38em plus.12em minus.2em\relax \mbox{\sref{theorem.13.36}{S13.36}\,\textsuperscript{\pageref*{proof.folio:theorem.13.36}}}.
\par\nobreak\noindent Equations\quad \mbox{\sref{equation.13.94}{(S13.94)}\,\textsuperscript{\pageref*{proof.folio:equation.13.94}}},\penalty0\hskip.38em plus.12em minus.2em\relax \mbox{\sref{equation.13.95}{(S13.95)}\,\textsuperscript{\pageref*{proof.folio:equation.13.95}}},\penalty0\hskip.38em plus.12em minus.2em\relax \mbox{\sref{equation.13.96}{(S13.96)}\,\textsuperscript{\pageref*{proof.folio:equation.13.96}}},\penalty0\hskip.38em plus.12em minus.2em\relax \mbox{\sref{equation.13.97}{(S13.97)}\,\textsuperscript{\pageref*{proof.folio:equation.13.97}}},\penalty0\hskip.38em plus.12em minus.2em\relax \mbox{\sref{equation.13.98}{(S13.98)}\,\textsuperscript{\pageref*{proof.folio:equation.13.98}}},\penalty0\hskip.38em plus.12em minus.2em\relax \mbox{\sref{equation.13.114}{(S13.114)}\,\textsuperscript{\pageref*{proof.folio:equation.13.114}}}.
\endgroup
\endgroup
\endgroup
\restoregeometry
\setlength{\hoffset}{\MainHOffset}\setlength{\voffset}{\MainVOffset}

\clearpage
\section*{Translation tests for the physical Wilson spectrum}

This supplement concerns the uniform estimate needed in
Theorem~\ref{thm:conditional-main}. It also distinguishes that estimate
from the ultraviolet conclusions of Theorem~\ref{thm:ch8-YM-uv-trajectory}.
Corollary~\ref{cor:ch8-not-mass-gap} treats separately supplied
dynamics. Whether the physical generators of a tuned Wilson family
can violate the uniform bound remains open here.

\paragraph{One physical sector.}
Use a nontrivial compact connected second-countable Hausdorff group,
a faithful continuous finite-dimensional unitary representation $\pi$,
and Haar probability. Write $X=G^{E_n}$ for the periodic spatial lattice
of side $n\geq2$, with product Haar probability $\nu$.
At spacing $a>0$ and coupling $\beta>0$, let $K$ be the interacting
Wilson slab kernel, $\lambda$ the norm of its integral operator and
$\Omega>0$ the normalized continuous ground state. Both conventions
for the additive spatial constant are allowed. Write
\begin{equation}
 \rho=\Omega^2\nu,\qquad
 D(y,x)=\frac{K(y,x)\Omega(x)}{\lambda\Omega(y)},
\end{equation}
\begin{equation}
 p_y(dx)=D(y,x)\nu(dx),\qquad Q(dy,dx)=\rho(dy)p_y(dx).
\end{equation}
Let $R$ denote the ground-state transform of the normalized transfer
restricted to the full centered gauge-invariant space. Its positive
norm $r$ is attained by a unit centered mode with continuous
representative $F$. With $H$ the physical logarithmic Hamiltonian of
this same transfer, put $m=\inf(\sigma(H)\cap(0,\infty))$.
The unitary ground-state transformation and spectral calculus give
$r=\exp(-am)$. Reversibility gives stationarity, and
$\int F(x)p_y(dx)=rF(y)$ holds everywhere by continuity and full support.
In particular,
\begin{equation}
 \int |F(x)-rF(y)|^2\,Q(dy,dx)=1-r^2.
\end{equation}

\paragraph{How the single translation can lose the rate.}
For $h\in X$ set
\begin{equation}
 V(h)=\int\min\{\Omega(x)^2,\Omega(hx)^2\}
                 |F(x)-F(hx)|^2\,\nu(dx).
\end{equation}
Suppose the absolute change of the temporal slab score multiplied
by $\beta$ is at most $c>0$, uniformly in both configurations.
For a change on a single link by $g$, it suffices that
$\beta\sqrt{2w_\pi(g)}\leq c$, where
$w_\pi(g)=1-\operatorname{Re}\operatorname{tr}\pi(g)/\dim\pi$.
All vacuum and mode factors in $V$ depend on the side and coupling.
At a fixed cutoff continuity gives $V(h)\to0$ as $h\to1$,
uniformly over the finitely many link choices. Strict positivity
alone therefore gives no specified physical rate.

For every such change there are two bounds,
\begin{equation}
 e^{-c}V(h)\leq 4(1-r^2),\qquad
 e^{-2c}r^2V(h)\leq (1-e^{-2c})^2(1-r^2).
\end{equation}
Indeed the cross ratio of the two rows at $x$ and $hx$ lies between
$e^{-2c}$ and $e^{2c}$ since the spatial and vacuum factors cancel.
If $e^{-c}p_x\leq p_{hx}$ fails, a witness to failure for the densities
and the cross ratio imply $e^{-c}p_{hx}\leq p_x$.
In either direction the rows dominate a common measure of mass $e^{-c}$.
Insert $rF(y)$ between $F(x)$ and $F(hx)$, square and integrate against
this common measure. The right side is bounded by twice the sum of
the two row prediction errors. Multiplication by the smaller ground
density and Haar translation give the first inequality.

For the second let $p=p_x$, $q=p_{hx}$, $d=e^{-2c}$.
Normalization and the cross ratio imply $dq\leq p$ and $dp\leq q$.
Writing $u=pF$ and $v=qF$, integrate
$|F-(u-dv)/(1-d)|^2$ against $p-dq$. Nonnegativity yields
\begin{equation}
 d|u-v|^2\leq (1-d)(\operatorname{Var}_p F-d\operatorname{Var}_q F).
\end{equation}
Add $d$ times the reversed inequality and divide by $1+d$.
Now substitute the two row means, multiply by the smaller ground
density and integrate. The mean row variance is $1-r^2$.

If $m\leq M$, $M>0$ and $aM\leq1/4$, then $1-r^2\leq2aM$
and $r^2\geq1/2$. Thus a necessary condition for
$e^{-2c}V(h)\geq64at$ at $t>0$ is
\begin{equation}
             4t\leq Mc^2,\qquad 8t e^c\leq M.
\end{equation}
These restrictions leave intermediate budgets undecided.
The common upper bound $M$ is an explicit hypothesis.

\paragraph{A sharp test with finite linear combinations.}
Take any identity neighborhood $S$ in $G$ and intersect it with
$\{g:\beta\sqrt{2w_\pi(g)}\leq c\}$. The resulting set $U$ is still
an identity neighborhood. Let $\mathcal L_U$ be the complex linear span
of the functions
\begin{equation}
 B(y,x)-B(y,h^{-1}x),\qquad B\in C(X\times X,\mathbb C),
\end{equation}
where $h$ changes one link by an element of $U$. Define
\begin{equation}
 J(A)=2\operatorname{Re}\langle F(x),A/D\rangle_{L^2(Q)}
                         -\|A/D\|_{L^2(Q)}^2.
 \qquad \sup_{A\in\mathcal L_U}J(A)=1-e^{-2am}.
\end{equation}
To prove the equality, Haar invariance gives $\int A(y,x)\nu(dx)=0$,
so $A/D$ is orthogonal to every continuous function of $y$.
Completing the square gives
\begin{equation}
 J(A)=1-r^2-\|F(x)-rF(y)-A/D\|_{L^2(Q)}^2.
\end{equation}
The continuous target $D(y,x)(F(x)-rF(y))$ has zero Haar mean
in $x$ for each $y$. Every continuous function with this property
belongs to the uniform closure of $\mathcal L_U$. Indeed the subgroup
generated by $U$ is open and closed, hence all of $G$. Telescoping
translated functions therefore gives differences for every translation
of the finite product. Haar averaging in the quotient by the closed
span sends each such function to zero and preserves its class.
Since $1/D$ is bounded at this cutoff, uniform approximation proves
the equality. The test permits arbitrary continuous $B$ and does
not control the number of summands or $\|1/D\|_\infty$ across cutoffs.

\paragraph{Order of the quantifiers.}
Let $i$ run over all admissible cutoff and volume labels of a family
as above, with $a_i$ accumulating at zero. For example, the depth $k$
in $a_i=a_{\rm phys}L^{-k}$ is distinct from the side count $n_i$.
Fix the physical Hamiltonians and modes before choosing arbitrary
positive $c_i$ and neighborhoods $S_i$. The following are equivalent.
\begin{itemize}
\item Some $b,\epsilon>0$ satisfy $m_i\geq b$ whenever $a_i\leq\epsilon$.
\item Some $t,\epsilon>0$ satisfy, for every $i$ with $a_i\leq\epsilon$,
$J_i(A_i)\geq16a_it$ for some $A_i\in\mathcal L_{U_i}$.
\item Along every sequence with $a_i\to0$ there is a positive
sequence-dependent $t$ for which this test succeeds infinitely often.
\end{itemize}
For the first implication take $t=b/32$ and restrict to $a_i b\leq1/2$.
Then $1-e^{-2a_i m_i}\geq a_i b>16a_i t$. The second implies the third.
Success forces $8t\leq m_i$ by $1-e^{-2a_i m_i}\leq 2a_i m_i$.
If the first condition fails, one can choose spacings and edges
simultaneously tending to zero, contradicting the third.
The uniform construction of such tests on a tuned family, and
the identification of its continuum fields, remain separate problems.

\clearpage
\section*{Why the tuning of the plaquette coefficient matters}

Here is a limitation on the use of the preceding test. Keep the
interacting spatial plaquettes and the full space of gauge-invariant
states on a periodic lattice. The spacing and the side count alone
cannot ensure a positive uniform lower bound on the physical energy
edge. The path below is not known to satisfy
Hypothesis~\ref{hyp:ch8-bare-transversality}.

\paragraph{A uniform estimate for the mean action.}
Let $J=3n^3$, $\theta=\beta J$ and write $s(U)$ for the mean
of $w_\pi$ over the $J$ spatial plaquettes. Write $\tau(U,V)$
for the mean of $w_\pi(U_eV_e^{-1})$ over the $J$ spatial links.
Remove the scalar factor from the kernel of the preceding section.
In this section $K_0$ and $\lambda_0$ refer to the resulting kernel
and its norm,
\begin{equation}
 K_0(U,V)=\exp\{-\theta[s(U)/2+\tau(U,V)+s(V)/2]\}.
\end{equation}
The stationary pair law $Q$ and the normalized transfer are unchanged.
Both marginals equal $\rho$. Integration of
$\log(K_0(U,V)\Omega(V)/(\lambda_0\Omega(U)))$ against $Q$
cancels the two vacuum terms. Nonnegativity of relative entropy gives
\begin{equation}
 \theta\,\mathbb E_Q[s(U)+\tau(U,V)]\leq-\log\lambda_0 .
\end{equation}
All densities are positive and continuous at the fixed cutoff.
Equivalently one may apply $\log x\leq x-1$ to the reciprocal row
density, whose expectation is one.

For $\delta>0$ let $U_\delta=\{g:w_\pi(g)<\delta\}$ and let
$\mu$ be Haar probability. Under the normalized Hilbert--Schmidt
distance of the representation, the squared distance of $g$ to the
identity is $2w_\pi(g)$. On $U_\delta^{J}$ each spatial square
has cost at most $16\delta$ and each temporal comparison between
two such configurations has cost at most $4\delta$. Testing on the
normalized indicator of this product set therefore gives
\begin{equation}
 \lambda_0\geq \mu(U_\delta)^J e^{-20\delta\theta},\qquad
 \mathbb E_Q[s+\tau]\leq20\delta-
                  \frac{\log\mu(U_\delta)}{\beta}.
\end{equation}
For fixed group and representation the right side can be made
arbitrarily small uniformly over the spatial side count by choosing
$\delta$ first and then increasing $\beta$.

\paragraph{An untuned family in the defining representation of $\mathrm{SU}(2)$.}
For $\beta\geq1$ set
\begin{equation}
 \varepsilon_\beta=\frac{10+8\log(1+2\sqrt\beta)}{\beta}.
\end{equation}
Then $\mathbb E_Q[s+\tau]\leq\varepsilon_\beta$. Indeed,
in the normalized matrix norm the group lies on the unit sphere in
real dimension eight. A maximal $r$-separated set covers the group
by radius-$r$ balls, with cardinality at most $(1+2/r)^8$ by
packing disjoint ambient balls of radius $r/2$. One can take
separation at least $r$, so the covering balls are open. Use Haar
invariance with $r=\beta^{-1/2}$ and $\delta=1/(2\beta)$.
Spatial translation symmetry and uniqueness of the positive unit
vacuum imply that each individual spatial square and each temporal
link has expected cost at most $3\varepsilon_\beta$. Each orientation
has $n^3$ translates. For a temporal link, translate both slices
together. Kernel equivariance and vacuum invariance preserve the
pair law. The sum of the $n^3$ translates is bounded by the full
action, since the other link costs and both spatial half-actions
are nonnegative. Division by $n^3$ gives the factor three.

Let $A,B$ be the first and second positive winding holonomies based
at the same vertex, and put $x=\operatorname{tr}A/2$,
$y=\operatorname{tr}B/2$, $z=\operatorname{tr}(AB)/2$.
All are real and gauge invariant. Multiplying the first-direction
links across one periodic seam by $-I$ preserves spatial squares and,
on both slices simultaneously, temporal comparisons. It preserves
Haar measure and the positive unit vacuum. It reverses $x$ and $z$.
The second seam reverses $y$ and $z$. Thus all three tests are centered
on the full gauge-invariant space.

For group-valued words $U,V$ on either probability space $\lambda=\rho,Q$, set
\begin{equation}
 d_\lambda(U,V)^2=\mathbb E_\lambda\|(U-V)e_1\|^2
                  =2\mathbb E_\lambda w_\pi(UV^{-1}).
\end{equation}
The second identity follows from the defining $\mathrm{SU}(2)$
representation. It gives bi-invariance, and the triangle inequality
holds in $L^2$. Interchanging a horizontal and a vertical step
across a unit square costs at most $\sqrt{6\varepsilon_\beta}$ in
$d_\rho$, even with a common prefix and suffix. Sweeping each of the
$n$ rows of the lifted square in turn compares $AB$ and $BA$ by
$n^2$ such interchanges. Periodicity identifies the opposite sides.
Hence for $C=ABA^{-1}B^{-1}$,
\begin{equation}
 \mathbb E_\rho w_\pi(C)=\tfrac12d_\rho(AB,BA)^2
     \le 3n^4\varepsilon_\beta.
\end{equation}
The determinant-one trace identity gives
\begin{equation}
 1-w_\pi(C)/2=x^2+y^2+z^2-2xyz\leq2(x^2+y^2+z^2).
\end{equation}
If $3n^4\varepsilon_\beta\leq1$, some test $f$ among the three
has $\|f\|_{L^2(\rho)}^2\geq1/12$. The half-trace is the real part of the first diagonal entry,
so its $L^2$ difference is bounded by $d_Q$ on the two evaluations.
A word of length $k$ costs at most $k\sqrt{6\varepsilon_\beta}$ by
changing one link at a time. The three test words have $k\le2n$.
It follows that
\begin{equation}
 \mathbb E_Q|f(U)-f(V)|^2\leq2(2n)^2\,3\varepsilon_\beta .
\end{equation}
The Rayleigh quotient for the centered transfer now yields
\begin{equation}
 1-r\leq\frac{\mathbb E_Q|f(U)-f(V)|^2}{2\|f\|_{L^2(\rho)}^2}
 \leq144n^2\varepsilon_\beta.
\end{equation}
If the last expression is at most $1/2$, the physical edge satisfies
$m=-\log r/a\leq288n^2\varepsilon_\beta/a$.

Take $\beta=n^6$ and $a=b/\sqrt n$, with fixed $b>0$.
For $n\ge100$, $1+2n^3\le3n^3$ and
$10+8\log(1+2n^3)\le26+24\log n\le26n$.
Both smallness conditions hold, $na=b\sqrt n\to\infty$, and
\begin{equation}
 0\le m\le\frac{288(26+24\log n)}{b n^3\sqrt n}
           \le\frac{7488}{b n^2}.
\end{equation}
Thus $m=O(n^{-7/2}\log n)\to0$. Taking $b=a_{\rm phys}$
and $n=L^{2j}$ gives $a=a_{\rm phys}L^{-j}$ for $L\ge2$ integral.
Every single-translation rate in the preceding section is then
bounded by $m/8$ and tends to zero. The winding tests need not
survive as local states in the thermodynamic limit. This example
leaves both the prescribed tuning and the iterated limits of the
continuum construction undecided.

\clearpage
\section*{A spectral test on local probes at positive physical times}

Here is a partial route to the time-translation conclusion in
\cref{thm:conditional-main,thm:main-construction}. It gives a time
evolution on a specified cyclic space. Its identification with the
space of local Yang--Mills fields requires further arguments.

\paragraph{The data.}
Take the physical Wilson transfers $T_i$ on the gauge-invariant spaces
of spatial three-tori. Use $N_i\geq2$, positive couplings $\beta_i$,
and physical spacings $a_i>0$ tending to zero. Write $T_i=e^{-a_iH_i}$
with $H_i\geq0$, and let $\Omega_i$ be the normalized ground vector.
For a countable set $D$ take probes $v_i(d)$, each eventually bounded
in norm, including $v_i(1)=\Omega_i$. Put
\begin{equation}
 x_i(d)=v_i(d)-\langle\Omega_i,v_i(d)\rangle\Omega_i,
 \qquad \mu_{i,d}(B)=\|E_{H_i}(B)x_i(d)\|^2 .
\end{equation}
Fix $m>0$. The following two estimates suffice for a nontrivial
subsequential time evolution with a simple vacuum and a gap at least $m$:
\begin{align*}
 &\lim_i\mu_{i,d}([0,r])=0
       &&(d\in D,\ 0\leq r<m),\\
 &\liminf_i\mu_{i,d_0}([0,R])>0
       &&\text{for some }d_0\in D\text{ and }R<\infty,\ R\geq0 .
\end{align*}
The first window includes zero. Thus a positive amount of spectral
weight tending to zero energy would violate the test. The second
estimate rules out loss of all centered probes at infinite energy.
The finite-volume representatives, normalization and logarithm are
fixed before these tests are imposed.

\paragraph{Choice of a common subsequence.}
Write $S_i(t)=e^{-tH_i}$. Each scalar pairing
$\langle v_i(d),S_i(t)v_i(e)\rangle$, $t>0$, is eventually bounded.
Take its limit $M_{de}(t)$ along a single ultrafilter refining the
tail filter. Positivity and convexity of diagonal Laplace transforms
pass to this limit, giving continuity on the open time axis.
Polarization gives the same continuity for the mixed entries.
Select a subsequence for all pairs at all positive rational times by
diagonal extraction. Monotonicity of the four polarized diagonal
functions then squeezes every moving-time value whose times converge
to a strictly positive number. This applies in particular to
$a_i\lceil t/a_i\rceil$ and hence to integer powers of $T_i$.
The argument gives a common limit along the selected subsequence.
Independence of the choice requires additional estimates.

\paragraph{Construction and centering.}
On formal symbols $(s,d)$, $s>0$, use Gram matrix
$M_{de}(s+r)$ for the pair $(s,d),(r,e)$. It is a limit of Gram
matrices of the vectors $S_i(s)v_i(d)$. Quotient the finite linear
span by the zero seminorm and complete, writing $p(s,d)$ for the
resulting vectors. Shifting the wait by $t\geq0$ gives a symmetric
contraction by passage of the finite Gram inequalities to the limit.
Continuity of the entries gives strong continuity on the span, hence
on its completion. The semigroup has a nonnegative self-adjoint
generator $H$. The vector $\Omega=p(1,1)$ has norm one and is fixed.
If $P$ denotes its rank-one projection, the $(1-P)p(s,d)$ span a dense
subspace of $\Omega^\perp$. Their diagonal heat pairings are limits of
$C_{i,d}(2s+t)$, where $C_{i,d}(u)=\int e^{-uE}\,d\mu_{i,d}(E)$.

\paragraph{Exclusion on the entire complement.}
For $t>0$, $s>0$ and $0\le r<m$,
\begin{equation}
 C_{i,d}(2s+t)\leq\mu_{i,d}([0,r])+e^{-rt}C_{i,d}(2s).
\end{equation}
Pass to the subsequential limit and then take $r\uparrow m$.
For each centered generator $y$ the resulting diagonal bound is
$\langle y,e^{-tH}y\rangle\leq e^{-mt}\|y\|^2$.
For any $0\le q<m$, multiplying by $e^{qt}$ and sending $t$ to
infinity shows that $E_H([0,q])y=0$. Boundedness of the projection
and density give its vanishing on the whole complement. Exhaustion
excludes $[0,m)$ there, including additional stationary states.
The second window supplies a strictly positive centered heat value
since $C_{i,d_0}(t)\geq e^{-tR}\mu_{i,d_0}([0,R])$. Splitting a
positive time into waits $t/4$ on either side and a central time $t/2$
shows that the same completed space contains an excited state.
The positive spectral threshold belongs to the spectrum, with no
assertion that it is an eigenvalue.

\paragraph{Power tests.}
The first window follows if for every $d$, $0\le r<m$ and $\epsilon>0$,
eventually there is an integer $k\geq0$ such that
\begin{equation}
 e^{ka_i r}\langle x_i(d),T_i^k x_i(d)\rangle<\epsilon .
\end{equation}
Indeed the left side bounds $\mu_{i,d}([0,r])$ from above.
The second window is equivalent, for bounded centered probes, to a
strictly positive eventual lower bound for one centered rounded power
at a fixed physical time $t>0$. For the converse, use
$C_{i,d}(t)\leq\mu_{i,d}([0,R])+e^{-tR}\|x_i(d)\|^2$ and take $R$
large. For the direct implication the rounded time is eventually
at most $t+1$.

\paragraph{Scope of the identification.}
Suppose a second nonnegative self-adjoint heat evolution admits a total
family $w(d)$ with these same mixed pairings at every positive time.
The map $p(s,d)\mapsto e^{-sA}w(d)$ preserves the Gram matrix.
Its range is dense by continuity at zero and totality. Its unitary
extension intertwines all heat operators and therefore the full
graphs and domains of the generators. This argument requires the
comparison and totality on the intended physical space. It gives
no lower bound on finite-volume states invisible to these probes.
Neither of the two window estimates has been derived here for the
tuned local fields.

\clearpage
\section*{Time translations and identification of the cyclic space}
We record two implications used in studying
\cref{thm:os-reconstruction-quoted,thm:ch12-os-reconstruction,thm:reconstruction}.
Write $S_i(t)=e^{-tH_i}$ and $U_i(u)=e^{iuH_i}$ for a family of
nonnegative self-adjoint Hamiltonians in physical units.

\paragraph{Positive waits.}
Suppose that, along a common nontrivial filter, all
$\langle v_i(x),S_i(t)v_i(y)\rangle$ converge to $M_{xy}(t)$ for
$t>0$. Write $p(s,x)$, $s>0$, for the vectors in the Hilbert completion
with Gram kernel $M_{xy}(s+r)$ and $H$ for the generator of positive
shifts on this completion. Then for every real $u_i\to u$,
\begin{equation}
 \langle S_i(s)v_i(x),U_i(u_i) S_i(r)v_i(y)\rangle
 \longrightarrow
 \langle p(s,x),e^{iuH}p(r,y)\rangle .
\end{equation}
Indeed, reserve $r/2$ of the right wait. The remaining vectors have
eventually bounded norms by the positive-time diagonal limits. The
difference of the corresponding matrix elements of $e^{izH_i}$ and
$e^{izH}$ is thus locally uniformly bounded for $\operatorname{Im}z>0$.
It tends to zero on the positive imaginary axis by the semigroup
identities. The Cauchy estimates give local equicontinuity, and every
ultrafilter limit is analytic and vanishes by the identity theorem.
Evaluate at $z=u_i+ir/2$. This argument makes no assertion about
unsmoothed boundary values.

\paragraph{Removal of the wait.}
If each raw family is eventually bounded, the vectors $p(s,x)$ have
a strong limit $P(x)$ as $s\downarrow0$. Indeed their norms are
bounded by contractivity and the positive-time diagonal limits. For
$0<t\le s$, symmetry and contractivity give
\begin{equation}
 \|p(s,x)-p(t,x)\|^2\le\|p(t,x)\|^2-\|p(s,x)\|^2 .
\end{equation}
The right side tends to zero by monotonicity. Strong continuity
then gives $e^{-sH}P(x)=p(s,x)$. The norm of $P(x)$ can be smaller
than a limiting raw norm if energy escapes to infinity.

\paragraph{A converse and a density test.}
For a sequence of cutoffs suppose the real-time pairings of all raw
probes converge pointwise to continuous functions $w_{xy}(u)$.
The diagonal values at zero bound the probe norms. Fourier inversion
of $e^{-|x|}$, spectral integration and dominated convergence give
\begin{equation}
 M_{xy}(t)=\int_{\mathbb R}
 \frac{2\,w_{xy}(2\pi b t)}{1+(2\pi b)^2}\,db,\qquad t\ge0.
\end{equation}
This also holds for sampled times $t_i\ge0$ tending to $t$ since,
for $|s-t|\le r$ and $s,t\ge0$,
\begin{equation}
 \|(S_i(s)-S_i(t))v\|^2\le \|v\|^2-\|S_i(r)v\|^2 .
\end{equation}
Use the limit at fixed positive $r$ before sending $r$ to zero.
Continuity at zero now gives $\langle P(x),P(y)\rangle=w_{xy}(0)$.
If $U_i(u)v_i(x)=v_i(\sigma_u x)$, the positive-wait result and
density give $e^{iuH}P(x)=P(\sigma_u x)$. A vector orthogonal to every
$P(x)$ is orthogonal to every $p(s,x)$ by the same Fourier identity.
Thus the raw probes span densely. For words this identifies the
completion with the cyclic space determined by their limiting Gram
matrix.

\paragraph{Locality.}
Let $W_i(r)$ be a word vector and $J$ the adjoint on letters.
For a spacelike pair $a,b$, take $l=abr$ and $l=bar$ in turn.
It suffices that
\begin{equation}
 \lim_{j\to\infty}\lim_{i\to\infty}
 \big(\langle W_i((Ja)l),S_i(\tau_j)W_i(br)\rangle
 -\langle W_i((Jb)l),S_i(\tau_j)W_i(ar)\rangle\big)=0
\end{equation}
for every $r$ and positive $\tau_j\to0$, with the diagonal continuity
and word bounds above. Cauchy--Schwarz and the time estimate allow
removal of the waits. Subtracting the two resulting tests gives
$\|W_i(abr)-W_i(bar)\|^2\to0$, hence commutation on the cyclic domain.
Deriving the required mixed word limits, exchange estimates and
identification with the unflowed Wilson fields remains an independent
problem.

\clearpage
\section*{Finite translation sums and the geometry of a Wilson row}

Consider the translation test above for a compact connected Lie group
of positive dimension $d$ with a smooth faithful unitary representation
$\pi$. Use the same spatial torus, centered physical mode $F$,
transition density $D$, vacuum law $\rho$ and energy threshold $m$.
Write $X=G^E$, $J_0=|E|=3N^3$ and $r=\exp(-am)$.
Here $N$ counts sites along a spatial side.

For a prescribed finite set generating a dense subgroup, uniform
approximation gives every strict lower threshold below the supremum.
Exact attainment with smooth coefficients uses the additional
choice of generators made below.

\paragraph{Attainment with prescribed translations.}
Fix any allowed identity neighborhood $U$. There are $d$ elements
$g_j\in U$ such that every smooth function $A(y,x)$ of zero Haar
integral in $x$ has the representation
\begin{equation}
 A(y,x)=\sum_{e\in E}\sum_{j=1}^d
 \bigl[B_{ej}(y,x)-B_{ej}(y,h_{ej}^{-1}x)\bigr],
\end{equation}
where $h_{ej}$ acts by $g_j$ on link $e$ alone and the $B_{ej}$ are
smooth. In particular the maximizing function
$A_*=D(y,x)(F(x)-rF(y))$ has this form. Indeed the eigenvalue
equations with nonzero eigenvalues give smooth representatives of
$\Omega$ and $\Omega F$, and $\Omega$ is strictly positive. Therefore
$J(A_*)=1-r^2$ is attained with at most $J_0d$ terms. The norms of the
coefficients may depend on the cutoff and the neighborhood.

To see the representation, choose a basis $Z_j$ of the Lie algebra
with $\exp(2\pi Z_j)=1$. Such elements span since every one-parameter
subgroup has compact connected abelian closure and the integral lattice
of this torus spans its Lie algebra. Set $g_j=\exp(\theta Z_j)$ with
$\theta=2\pi\sqrt{2}/M$ for a sufficiently large positive integer $M$.
The powers generate dense subgroups of the respective circles. Products
of the circles contain an identity neighborhood by the inverse function
theorem, so together the $g_j$ generate a dense subgroup of $G$.

Enumerate the $l=J_0d$ circle actions on $x$ and let $P_k$ be their
averages. Put $P=P_l\cdots P_1$. By the same inverse function argument,
the translation law defining $P$ dominates a positive multiple of Haar
measure restricted to a symmetric open identity neighborhood $V$ in $X$.
Some $V^q=X$ with $q\ge2$ by connectedness and compactness. The
$q$-fold convolution of the indicator of $V$ is continuous by
translation continuity in $L^2$ and strictly positive throughout $V^q$
by openness. Hence the law defining $P^q$ dominates $\delta\nu$ for
some $\delta>0$.

On functions centered in $x$, the operator $P^q$ therefore contracts
the supremum norm by a factor at most $1-\delta$. The same estimate
applies to derivatives in $y$ and derivatives generated by right
multiplication of $x$, since they commute with the averages and preserve
centering. These span the derivatives in smooth frames.
Thus $B=\sum_{n\ge0}P^n A$ converges smoothly and $(I-P)B=A$.
Telescoping expresses $A$ as a sum of functions
$C_k=(I-P_k)P_{k-1}\cdots P_1B$, each centered on its own circle.

For that circle take Fourier coefficients $C_{k,n}$ in the parameter
$t$ of $C_k(y,\exp(-tZ_k)x)$, where the generator now acts on its
specified link. The coefficient at zero vanishes. Translation through
$\theta$ multiplies the $n$th coefficient by $e^{in\theta}$.
For $n\ne0$ one has $|1-e^{in\theta}|\ge c_M/|n|$. In fact if $m'$
is a nearest integer to $n\sqrt2/M$, factor the nonzero integer
$2n^2-M^2(m')^2$ and use $|m'|\le\sqrt2|n|/M+1/2$.
Repeated integration by parts gives rapid decay of the coefficients
with every fixed derivative. The smooth sum
$\sum_{n\ne0} C_{k,n}/(1-e^{in\theta})$ consequently has the desired
difference $C_k$.

In this argument it suffices to have the contraction on the centered
space, the centered circle orbits with the indicated rotation law,
and bounds $O(|n|^{-3})$ on their Fourier coefficients in the
uniform norm and after every fixed derivative in a covering atlas.
Indeed one can take $c_M=1/[M(4+M)]$. After division the majorants
are summable at every derivative order. These estimates depend on
the choice of circles and on the cutoff.

\paragraph{Comparison of several input rows.}
Let $s_j(y)$ be finitely many measurable inputs and $c_j(y)$
measurable complex coefficients with $\sum_j c_j(y)=0$. Suppose
\begin{equation}
 \int\left|\sum_j c_j(y)D(s_j(y),x)/D(y,x)\right|^2 p_y(dx)\le1.
\end{equation}
Multiply the sum inside the modulus by $F(x)-rF(y)$ and integrate in
$p_y$. The result is $r\sum_j c_j(y)F(s_j(y))$. Cauchy--Schwarz gives
\begin{equation}
 r^2\int\left|\sum_j c_j(y)F(s_j(y))\right|^2\rho(dy)\le1-r^2.
\end{equation}
A lower bound $ab$ on the integral with $b>0$ and $ab\le1$ implies
$1-r^2\ge ab/(1+ab)\ge ab/2$, hence $m\ge b/4$ and
$J(A_*)>16a(b/64)$. This test retains all mixed terms in the
normalization of the row differences.

\paragraph{Sharpness of the input comparison.}
For the same Wilson slab at fixed cutoff and $\beta>0$, fix an
arbitrary identity neighborhood $U_X$ in the whole slice group $X$.
The supremum of the integrated squared response
$\int|\sum_j c_j(y)F(h_jy)|^2\rho(dy)$, subject to the preceding
zero sum and unit cost constraints, equals
\begin{equation}
 (1-r^2)/r^2=\exp(2am)-1 .
\end{equation}
Here one may require a finite set of \emph{fixed} shifts $h_j\in U_X$
and smooth coefficient functions. These input shifts can change more
than one link. The single-link restriction in the translation test
on the output is unchanged. The step from a fixed row with
unrestricted inputs to such a common list uses the local density
and patching arguments below. A rowwise supremum alone would not
justify that step.

To prove the reverse inequality, fix $y$ and let
$R_s(x)=D(s,x)/D(y,x)$. The span of $R_s-1$ for $s\in U_X y$
is dense in the centered part of $L^2(p_y)$. Indeed if $w$ annihilates
these differences, subtract its $p_y$-mean to obtain $w_0$ with
$\int w_0\,dp_s=0$ throughout $U_X y$. Every density involved is
bounded above and below by positive constants at this cutoff. Thus
$\Omega w_0\in L^2(\nu)$ and
\begin{equation}
 s\longmapsto\int K(s,x)\Omega(x)w_0(x)\,\nu(dx)
\end{equation}
vanishes on a nonempty open set. This function is real analytic.
In exponential coordinates at a point of $X$, the representation
matrices are products of fixed matrices and matrix exponentials
of linear functions of the coordinates. The real traces in the
action extend holomorphically by extending each real analytic
matrix coefficient, using conjugated power series coefficients
for the conjugate terms. The extensions are uniformly bounded
on smaller closed polydiscs for all $x$ by compactness. This justifies
integration against the fixed $L^1$ weight. Connectedness extends
vanishing to all inputs. Injectivity of the Wilson slab for the
faithful representation implies $w_0=0$. When every $s\in X$ is
available, no analytic continuation is needed.

Let $\sigma(y)$ be the positive square root of
$\int |F(x)-rF(y)|^2p_y(dx)$. It is continuous and strictly positive
since $F$ is nonconstant and $p_y$ has full support. By the density
just proved, for any $\epsilon>0$ at each $y$ one can approximate
$\overline{F(x)-rF(y)}/\sigma(y)$ by a finite combination with norm
strictly less than one. First scale the target slightly inward, then
approximate it. Writing each difference as two terms, with the
identity shift included, gives coefficients of zero sum. The real
part of $r\sum_j c_j F(h_jy)$ can be made strictly greater than
$\sigma(y)-\epsilon$. For those fixed shifts and coefficients the
two strict inequalities persist on an open neighborhood of $y$ by
continuity. Use a finite subcover and multiply each list of
coefficients by its weight in a smooth nonnegative partition of unity.
Combine the lists, using the triangle inequality for the conditional
norm and linearity for the real part. This gives one finite test with
the same inequalities everywhere. Integrating the squared lower
bound $\max(\sigma-\epsilon,0)^2$, then letting $\epsilon$ decrease
to zero, proves the asserted supremum.

In particular if $m\ge b>0$ then some such test has integrated
squared response greater than $ab$, since $\exp(2am)-1\ge2ab$.
The converse lower bound $m\ge b/4$ for $ab\le1$ was proved above.
This equivalence supplies no uniform estimate of the response
along the tuning.

\paragraph{A sufficient estimate on the vacuum law.}
Use real Hilbert--Schmidt coordinates
$\Phi(x)=(\pi(x_e)/\sqrt{\dim\pi})_{e\in E}$ and their induced
bi-invariant product metric $g_0$. The Fisher information tensor is
\begin{equation}
 I_y(v,w)\equiv\int(\partial_v\log D(y,x))(\partial_w\log D(y,x))\,p_y(dx).
\end{equation}
The row log derivative is the centered version of
$\beta\langle d\Phi_y v,\Phi(x)\rangle$. Therefore a null vector
would make this pairing constant in $x$ by full support. Differentiating
at $x=y$ gives $\|d\Phi_y v\|^2=0$, so $v=0$ by faithfulness.
The metric is smooth and gauge invariant. Differentiation of the
row eigenvalue equation and Cauchy--Schwarz give
\begin{equation}
 r^2 |dF(y)|_{I^{-1}}^2\le\operatorname{Var}_{p_y}(F).
\end{equation}
One can take a real normalized edge mode since the kernel and vacuum
are real. For complex modes add the estimates for the real and imaginary
parts. Thus a lower bound $\kappa a$ on
$\int |df|_{I^{-1}}^2d\rho$ for every smooth centered invariant unit
function $f$ would give a common positive physical rate.

There is a loss if one simply uses $I\le\beta^2 J_0 g_0$.
Let $\lambda_{\rm std}$ be the best centered invariant Poincar\'e
constant for $g_0$ and $\rho$. Then
$\lambda_{\rm std}\le C(1+\beta)^2$ uniformly in $N$. Indeed take
$f(x)=d_0(1,U_p(x))$ for a single plaquette, with $d_0$ the corresponding
one-link distance. The function is gauge invariant and $2$-Lipschitz.
Move its first positive link by left multiplication $h_g$.
The normalized real trace is $1$-Lipschitz. The four affected spatial
terms of weight one half and the one temporal term give
$|\log K(h_gx,z)-\log K(x,z)|\le3\beta d_0(1,g)$.
The same estimate holds for the logarithm of $\Omega$ by its
positive integral equation. Hence if $d_0(1,g)<s$, Haar translation
gives
\begin{equation}
 \int |f(h_gx)-c|^2\rho(dx)\le e^{6\beta s}\int |f(x)-c|^2\rho(dx).
\end{equation}

Put $s=s_0/(1+\beta)$ for $s_0$ below the injectivity radius.
Every ball $B_s(z)$ contains a subball of radius $s/16$ on which
$|d_0(1,w)-d_0(1,z)|\ge s/8$. For $d_0(1,z)\ge s/4$ place the
center $s/4$ toward the identity along a minimizing path. Otherwise
place it at distance $s/2$ from the identity. The relative Haar volume
of the subball is bounded below by normal coordinates and translations.
Average over $g$ uniform in $B_s(1)$ and take $c=\int f\,d\rho$. Then
\begin{equation}
 c_G s^2\le 2(1+e^{6s_0})\operatorname{Var}_\rho(f).
\end{equation}
Convolving the distance class function with smooth central probability
kernels supported on shrinking identity balls preserves its Lipschitz
bound and gives uniform approximation. The smooth plaquette pullbacks
have gradient at most two, proving the asserted upper bound.
Consequently the comparison constant
$\lambda_{\rm std}/(\beta^2 J_0)$ is $o(a)$ if $\inf\beta>0$ and
$aJ_0\to\infty$. This conclusion concerns only the crude comparison.

\paragraph{A weighted divergence estimate.}
For a real unit centered edge mode choose a smooth vector field $V$
such that $-\operatorname{div}_\rho V=F$. At fixed cutoff this is
possible by solving the weighted Poisson equation, since the smooth
positive density is bounded above and below on the compact connected
slice. The gradient form is coercive on the centered Sobolev space,
and elliptic regularity gives smoothness. Write
$S(y)=\sum_p w_\pi(U_p(y))$ and $T(y,x)=\sum_e w_\pi(y_ex_e^{-1})$.
Differentiating the logarithm of the vacuum equation twice gives
\begin{equation}
 I=\nabla^2\log\Omega+\tfrac{\beta}{2}\nabla^2S+
                \beta\mathbb E_{p_y}\nabla_y^2 T .
\end{equation}
The last two terms together are bounded above by $C\beta g_0$.
Each local Hessian is bounded on at most four compact factors,
and each link occurs in four spatial terms and one temporal term.
Product Ricci curvature is also bounded above independently of $N$.

Set $U_0=-2\log\Omega$. Commuting derivatives gives
\begin{equation}
 \operatorname{div}_\rho(\nabla_V V)=
 \operatorname{tr}((\nabla V)^2)+V(\operatorname{div}_\rho V)
 +(\operatorname{Ric}+\nabla^2 U_0)(V,V).
\end{equation}
The left side integrates to zero. The middle term integrates to
$-\|\operatorname{div}_\rho V\|_2^2=-1$. Thus
\begin{equation}
 2\int I(V,V)d\rho\le B(V)-1,\qquad
 B(V)\equiv\int (|\nabla V|^2+C'(1+\beta)|V|^2)d\rho
\end{equation}
with $C'$ depending only on the group and representation.
As $\int dF(V)d\rho=1$, the directional covariance estimate yields
\begin{equation}
 r^2\le(1-r^2)\int I(V,V)d\rho,\qquad
 1-r^2\ge\frac{2}{B(V)+1},\qquad
 m\ge\frac{1}{a(B(V)+1)}.
\end{equation}
The unresolved estimate is to bound $a(B(V)+1)$ independently of
the admissible fine spacing and volume for suitable solutions on
the tuned Wilson trajectory. The construction and identification of
the limiting fields remain separate requirements.

\paragraph{An ultraviolet limitation on a single local test.}
Keep the same fixed compact connected group of positive dimension,
faithful representation, full Wilson spatial plaquettes and torus
of side at least two. The following estimates hold for all $\beta\ge1$
with constants independent of the volume. For a fixed spatial square $P$
let $f(x)=d_0(1,U_P(x))$. There are positive constants $c,C$ such that
\begin{equation}
 \operatorname{Var}_{p_y}(f)\ge c/\beta\quad\hbox{for every }y,\qquad
 c/\beta\le\operatorname{Var}_{\rho}(f)\le C/\beta .
\end{equation}

To specify the constants, write $s=s_0/\sqrt\beta$,
take $L>0$ with $w_\pi(g)\le d_0(1,g)^2\le Lw_\pi(g)$.
The Wilson sublevel covering estimate gives
$\mu(B_{s/16})\ge b\mu(B_s)$ with
$b=(32\sqrt{L}+1)^{-2(\dim\pi)^2}$. Use the distance
properties, minimizing segments and radius range described above.
For each row, use the first-link integration-by-parts identity below
and the bound $\sum_j X_j^2\log q\ge -B$ with $B=dC_1\beta$.
On the set $H$ below, parameterize the link geodesic on $[0,1]$.
Its log density has initial slope at least $-P$ and second derivative
at least $-Q$, with $P=s_0\sqrt{2dC_1}$ and $Q=C_1s_0^2$.
Given these geometric bounds and the identification of the transfer
with the heat operator, the argument gives the following estimates,
with $c=b s_0^2/[256(1+\exp(P+Q/2))]$. The upper variance
estimate can also be obtained directly from the uniform mean
slab action bound and translation invariance.

First, for either density $q=d\rho/d\nu$ or $q=dp_y/d\nu$ in the
variable $x$, one has $\nabla^2\log q\ge-C_1\beta g_0$ uniformly in
$y$. For $\rho$ use $q=\Omega^2$ and the Hessian identity above
with $I\ge0$. For $p_y$ use $\log q=\log K(y,x)+\log\Omega(x)$
up to a constant, with the same bounds on the local action Hessians.
Take an orthonormal basis of invariant derivatives $X_j$ on the
first link of the plaquette. The flows are geodesics. Integrating
$X_j(q X_j\log q)$ against Haar gives
\begin{equation}
 \int \sum_{j=1}^d|X_j\log q|^2 q\,d\nu
 =-\int\sum_{j=1}^d X_j^2\log q\, q\,d\nu\le d C_1\beta .
\end{equation}
A set $H$ of $q\nu$-measure at least one half therefore has first-link
log-density gradient at most $\sqrt{2d C_1\beta}$. For $x\in H$,
$s=s_0/\sqrt{\beta}$ and $d_0(1,g)<s$, the Hessian lower bound
integrated along the link geodesic gives
\begin{equation}
 q(h_gx)\ge c_* q(x),\qquad
 c_*=\exp(-s_0\sqrt{2d C_1}-C_1s_0^2/2).
\end{equation}
Thus $\int_H|f(h_gx)-b|^2 q(x)d\nu(x)\le c_*^{-1}\int|f-b|^2 q\,d\nu$.
The subball average used above, integrated only over $H$, yields
$c_G s^2/2\le2(1+c_*^{-1})\operatorname{Var}_{q\nu}(f)$.
This proves both lower bounds and sharpens the earlier upper
bound on $\lambda_{\rm std}$ to $C'\beta$.

For the upper variance bound write $K_\beta^0=\exp(-\beta A)$ where
$A=S(x)/2+T(y,x)+S(y)/2$. This omits a scalar factor and leaves
the normalized transfer unchanged. Write $\lambda_\beta$ for its
operator norm before gauge projection and $Q_\beta$ for its stationary
pair law. Gauge invariance and uniqueness of the positive unit vacuum
identify this vacuum and norm with the physical ones. Thus a lower
bound on the full norm may use a trial vector without gauge invariance.
For some constants $0<c_2<C_2$ one has
\begin{equation}
  (c_2\beta^{-d/2})^{J_0}\le\lambda_\beta,\qquad
  \lambda_{\beta/2}\le (C_2\beta^{-d/2})^{J_0}.
\end{equation}
Indeed $w_\pi(g)$ is comparable to $d_0(1,g)^2$ by the normalized
chord formula near the identity and faithfulness on the compact
complement. For the lower bound test on the normalized indicator of
the product of identity balls of radius $s_0/\sqrt\beta$. Its Haar
measure is at least $(c_3\beta^{-d/2})^{J_0}$ and $\beta A$ is bounded
above by a constant times $J_0$ on pairs in the set. For the upper
bound drop the nonnegative spatial costs. Both row and column
integrals are bounded by the $J_0$th power of
$\int_G e^{-\beta w_\pi(g)/2}\,d\mu(g)\le C_2\beta^{-d/2}$ by
normal coordinates and exponential decay outside a fixed ball.
Use the Schur bound.

Now use the positive unit $\beta$-vacuum as a test for
$\lambda_{\beta/2}$. Jensen's inequality yields
\begin{equation}
 e^{(\beta/2)\mathbb E_{Q_\beta} A}
 \le\mathbb E_{Q_\beta} e^{\beta A/2}
 \le\lambda_{\beta/2}/\lambda_\beta
 \le(C_2/c_2)^{J_0}.
\end{equation}
Hence $\mathbb E_\rho S\le\mathbb E_{Q_\beta}A\le C_4J_0/\beta$.
Spatial translation invariance gives $\mathbb E_\rho w_\pi(U_P)
\le3 C_4/\beta$. The distance comparison proves the upper bound
on variance.

Let $v=(f-\int f\,d\rho)/\sqrt{\operatorname{Var}_\rho(f)}$ and
write $P_a=e^{-aH_a}$ for the normalized transfer in the ground
representation. By stationarity and the conditional variance identity,
\begin{equation}
 1-\|P_a v\|^2=
 \frac{\int\operatorname{Var}_{p_y}(f)\rho(dy)}
      {\operatorname{Var}_\rho(f)}\ge\delta>0
\end{equation}
with a fixed $\delta<1$. Choose $\eta>0$ with
$1-e^{-2\eta}=\delta/2$. In the spectral probability law of $v$,
the mass of $[\eta/a,\infty)$ is at least $\delta/2$, by integrating
$1-e^{-2aE}$. Consequently for every fixed $t>0$,
\begin{equation}
 \limsup_{a\to0}\langle v,e^{-tH_a}v\rangle\le1-\delta/2 .
\end{equation}
In fact the heat pairing is at most $1-\delta$ as soon as
$t\ge 2a$, by monotonicity and the one-step norm estimate.
These unit tests cannot converge in heat pairings, including the
norm at zero, to a vector of a strongly continuous continuum
semigroup. This concerns the single shrinking plaquette with this
normalization. It does not decide the behavior of smeared observables
or the lower edge of the physical spectrum.

\clearpage
\section*{A test on projected Wilson rows}
\paragraph{Visible and discarded components.}
Consider the same finite periodic Wilson system, and fix a proposed
physical rate $b>0$. Put $s\equiv ab\leq 1/2$ and $q\equiv e^{-s}$.
Denote by $T$ the normalized transfer on the gauge-invariant space
before the ground-state transformation. Thus $T\Omega=\Omega$ and the
norm on $\Omega^\perp$ is $r=e^{-am}$. Let $z$ be a unit vector in
$\Omega^\perp$ with $Tz=rz$.

There is a useful comparison for an arbitrary closed subspace $Y$ of
$\Omega^\perp$. Write
$\mathcal D(x)\equiv\|x\|^2-\operatorname{Re}\langle x,Tx\rangle$
and take the orthogonal complement of $Y$ within $\Omega^\perp$.
If $L\geq0$, $M>b$ and
\begin{equation}
 \mathcal D(u)\leq aL\|u\|^2\quad(u\in Y),\qquad
 \mathcal D(v)\geq aM\|v\|^2\quad(v\in Y^\perp),
\end{equation}
then $m\leq b$ implies
\begin{equation}
 \|P_Yz\|^2\geq\frac{M-b}{M-b+L}.
\end{equation}
Indeed, writing $z=u+v$ in these two subspaces and subtracting the
two projected eigenvalue identities gives
$\mathcal D(v)-\mathcal D(u)=(1-r)(\|v\|^2-\|u\|^2)$.
The claim follows from $0\leq1-r\leq ab$.
No invariance of $Y$ under $T$ is needed.

\paragraph{A finite sum testing a prescribed physical rate.}
One can obtain a stronger detection bound using projected rows of the
Wilson kernel. Set $d\equiv |E_n|$ and
\begin{equation}
 Z(x,y)\equiv\beta\left(d+\sum_{e\in E_n}
 \frac{\operatorname{Re}\operatorname{tr}\pi(x_e y_e^{-1})}{\dim\pi}
 \right),\qquad 0\leq Z\leq2\beta d .
\end{equation}
Choose an integer $p$ with $e^{2\beta d}\leq (s/2)2^p$.
In the temporal part of $K$, replace $e^Z$ by
$\sum_{j=0}^{p-1}Z^j/j!$, preserving the factor $e^{-\beta d}$
and both spatial weights. Denote this kernel by $K_p$. Let $W_p$ be
the span of $\Omega$ and the orthogonal projections of the functions
$\overline{K_p(x,\cdot)}$ onto the gauge-invariant space, for all $x$.
This is finite dimensional by expansion in matrix entries of $\pi$ and
their complex conjugates. The bound
$2^p\sum_{j\geq p}Z^j/j!\leq e^{2Z}$ gives
$|K-K_p|\leq(s/2)K$. For $v\perp W_p$ in the physical space,
$K_pv=0$. Applying the full integral operator to $|v|$ and dividing
by its operator norm gives $\|Tv\|\leq(s/2)\|v\|$.

For any orthonormal basis $(b_j)_{j=1}^{D_p}$ of
$W_p\cap\Omega^\perp$ one has
\begin{equation}
 m>b\quad\Longleftrightarrow\quad
 \exists k\in\mathbb N_0,\qquad
 \sum_{j=1}^{D_p}\|T^k b_j\|^2
 \leq (1-s^2)q^{2k}.
\end{equation}
The powers are taken on the full physical space. If $m>b$,
the sum is bounded by $D_p r^{2k}$, and $r<q$.
Conversely, if $m\leq b$, then $r\geq q>1/2$.
Put $u=P_{W_p}z$ and $v=z-u$. Since $\Omega\in W_p$, the vector
$u$ is centered. Self-adjointness yields
\begin{equation}
 r\|v\|^2=\operatorname{Re}\langle z,Tv\rangle
 \leq(s/2)\|v\|,\qquad \|u\|^2>1-s^2 .
\end{equation}
Consequently, for every $k$,
\begin{equation}
 \sum_j\|T^k b_j\|^2
 \geq r^{2k}\sum_j|\langle z,b_j\rangle|^2
 = r^{2k}\|u\|^2>(1-s^2)q^{2k}.
\end{equation}
The strict threshold matters at $m=b$. A related test gives an explicit alternative for the spectral mass
on a closed interval. Let $P_H$ denote the spectral measure of $H$ and set
\begin{equation}
 W(b)\equiv\sum_j\|P_H([0,b])b_j\|^2.
\end{equation}
If $m>b$, then $W(b)=0$ by centering. If $m\leq b$, then
$P_H([0,b])z=z$ since $e^{-aH}z=e^{-am}z$ and the exponential is
injective on the nonnegative energy axis. Thus
\begin{equation}
 W(b)\geq\sum_j |\langle z,b_j\rangle|^2>1-s^2.
\end{equation}
In particular, even an upper bound $W(b)\leq1-s^2$ forces $W(b)=0$.

\paragraph{Testing without the vacuum or normalization.}
Let $U_p$ be the span of the projected rows alone, so that
$W_p=U_p+\mathbb C\Omega$. The relative error bound gives
$\|Tv\|\leq(s/2)\|v\|$ for every $v\perp U_p$ as well.
Write $K$ also for the unnormalized integral operator on the
full Haar space. The same inequality $m>b$ holds if and only if
there exist a unit vector $h\in U_p$, an orthonormal basis
$(f_j)$ of $U_p\cap h^\perp$ and an integer $k\geq0$ such that
\begin{equation}
 \sum_j\|K^k f_j\|^2\leq(1-s^2)q^{2k}\|K^kh\|^2 .
\end{equation}
All quantities in this test are defined without $m$, $\Omega$ or
$\|K\|$. The gauge-invariant subspace reduces $K$, where
$K=\|K\|T$ and $\|K\|>0$, so the common power cancels.

If $m>b$, choose $h=P_{U_p}\Omega/\|P_{U_p}\Omega\|$.
The denominator is positive since $\|T\Omega\|=1>s/2$.
Then $f_j\perp\Omega$ for every $j$, while
$\|T^kh\|\geq|\langle\Omega,h\rangle|>0$, and $r<q$ suffices.
In the opposite direction suppose $m\leq b$. For any trial $h$
choose a unit $w\in\operatorname{span}\{\Omega,z\}\cap h^\perp$.
For every $k$ and $x$ one has
\begin{equation}
 r^k|\langle w,x\rangle|\leq\|T^kx\|.
\end{equation}
Indeed, for $w=\alpha\Omega+\gamma z$ the vector
$r^k\alpha\Omega+\gamma z$ has norm at most one and maps under
$T^k$ to $r^kw$. Apply the estimate at $k=1$ to
$v=w-P_{U_p}w$. As before $\|v\|<s$. Since $h\in U_p$, the
projection of $w$ belongs to $U_p\cap h^\perp$. Parseval now gives
$\sum_j\|T^kf_j\|^2>(1-s^2)q^{2k}$ for every $k$, contradicting
the test since $\|T^kh\|\leq1$.

\paragraph{A fixed reference on the Haar space.}
There is also a test without a search over trial vectors.
Take $h$ to be the constant function $1$ on the gauge configurations.
For any orthonormal basis $(g_j)$ of the entire space $U_p$ and with
the inner product linear in its second argument, write
\begin{equation}
 D_y x=x-\frac{\langle y,x\rangle}{\langle y,y\rangle}\,y .
\end{equation}
Then
\begin{equation}
 m>b\quad\Longleftrightarrow\quad
 \exists k\geq0,\qquad
 \sum_j\|D_{K^kh}K^kg_j\|^2\leq(1-s^2)q^{2k}\|K^kh\|^2 .
\end{equation}
Here $h$ is gauge invariant and has norm one. The strict positivity
of $\Omega$ gives $\langle\Omega,h\rangle>0$, so $K^kh$ never vanishes.
Again the common normalization cancels. For $m>b$, choose
$c_j=\langle\Omega,g_j\rangle/\langle\Omega,h\rangle$.
The residual in each summand for $T$ is at most
$\|T^k(g_j-c_jh)\|\leq r^k\|g_j-c_jh\|$.
The sum is finite and $\|T^kh\|\geq|\langle\Omega,h\rangle|$, giving
the test. For $m\leq b$ choose $w$ perpendicular to $h$ in the same
two-dimensional plane as before. The bound
\begin{equation}
 \|T^k(g_j-c_jh)\|\geq r^k|\langle w,g_j\rangle|
\end{equation}
holds for every scalar $c_j$, hence also for the orthogonal residual.
Summing the squares uses the entire basis of $U_p$, since $h$ need
not belong to $U_p$. The visibility bound
$\|P_{U_p}w\|^2>1-s^2$ rules out the test.

A successful test supplies
$A\in\mathcal L_U$ with $J(A)>16a(b/32)$ by the preceding
translation argument. The same physical rate $b$ must work for every
sufficiently fine allowed spacing and volume. The integers $p,k$ and
the dimension $D_p$ may vary. Convergence on the specified comparison core
in the hypotheses of Theorem~\ref{thm:ch12-physical-time-mosco} does not give a bound for
this growing sum by termwise passage to the limit.

\clearpage
\section*{Regular levels and weighted variation on the link space}

We give some details of the geometric argument in
\cref{thm:ch3-invariant-cheeger}. Put $X=G^E$,
$d=\dim X>0$ and $V=\operatorname{Vol}(X)$.
All assertions below concern a fixed graph.

\paragraph{Critical values.}
Here is a proof of the scalar Sard assertion needed for the two
smooth functions in the median argument. Work in a coordinate
domain and let $S$ be any subset of the critical set of $f$.
Proceed by induction on $d$, starting with the discrete case.
Suppose that a smooth vector-valued map $g$ vanishes on $S$.
At each point of $S$ where $Dg\ne0$ a scalar component of $g$
has nonzero differential. Its zero set is locally a smooth
hypersurface. On this hypersurface the restriction of $f$ is
critical at all points of $S$ in the chart. By induction and a
countable covering, the image of this stratum has measure zero.
Starting with $g=Df$ and repeating on the remaining set, we
can discard a subset whose image is null so that
$Df,\ldots,D^df$ all vanish on the residual set $T$.
On a sufficiently small closed ball the mean value estimate,
applied successively to the derivatives, gives
\begin{equation}
 |f(y)-f(x)|\le C|y-x|^{d+1},\qquad x\in T,\quad y
 \text{ in the same ball}.
\end{equation}
Consequently the Hausdorff dimension of $f(T)$ is at most
$d/(d+1)$, again by countable covering. This proves the assertion
in the chart and hence on $X$.

\paragraph{The two volume densities.}
On the regular set of a real smooth observable $F$ use coordinates
$(r,z)$ with $r=F$. Denote the coordinate frame by $b_0,\ldots,b_{d-1}$
and its Gram matrix by $A$. The tangential minor $A_{\rm tan}$ omits
row and column zero. Writing $\nabla F=\sum c_i b_i$ gives $Ac=e_0$
and $c_0=|\nabla F|^2$. Expansion in the first column gives
\begin{equation}
 \sqrt{\det A_{\rm tan}}=|\nabla F|\sqrt{\det A}.
\end{equation}
Thus in the volume and hypersurface coordinate formulas the common
factor is the partition of unity times $w/V$. Integration first in $z$
gives the weighted coarea formula with the factor $2r$ on $r>0$.
The critical points contribute zero to the volume integral and their
values form a null set.

\paragraph{An invariant approximation.}
For a smooth invariant cut $U$ the signed distance, positive on $U$,
is invariant since the gauge action is isometric. In a sufficiently
small tubular neighborhood it is smooth. Compose it with a smooth
nondecreasing cutoff which agrees with the identity near zero and
is constant on either side outside the tube. The resulting smooth
invariant function $F$ satisfies $U=\{F>0\}$. The weighted area
$P(r)=\operatorname{Per}_w(\{F>r\})$ is continuous at zero by the
normal coordinate expression on finitely many compact patches of
the boundary. Take a nondecreasing smooth function $\chi$ equal
to zero on $(-\infty,0]$ and one on $[1,\infty)$. For $\delta>0$
put $g_\delta=\chi(F/\delta)^2$. Then $g_\delta\to{\bf1}_U$
pointwise. For $0\le s<1$ each set $\{g_\delta>s\}$ equals
$\{F>r_s\}$ for some $0\le r_s\le\delta$. Coarea therefore gives
\begin{equation}
 \left|\int_X |\nabla g_\delta|\,d\pi-P(0)\right|
 \le \sup_{0\le r\le\delta}|P(r)-P(0)|\longrightarrow0 .
\end{equation}
The estimate is independent of any lower bound for $|\nabla F|$
outside the tube. It also preserves the volume normalization in
\eqref{eq:ch3-weighted-perimeter}.

\paragraph{A variational alternative.}
On the same smooth invariant cuts let $h_{\rm var}$ be the infimum
of the ratios in \eqref{eq:ch3-invariant-cheeger} with numerator $p$
ranging over limits of upper bounds for $\int |\nabla g_n|\,d\pi$,
where $0\le g_n\le1$ are smooth and converge almost everywhere to
$\mathbf{1}_U$. Then $0<h_{\rm var}<\infty$ and
$\lambda_1^{\rm inv}\ge h_{\rm var}^2/4$ in the nonempty case.
Indeed, take any nonnegative lower bound $h$ on these ratios.
For a smooth invariant $f$ with $\pi(f>0)\le1/2$, set $F=f_+^2$.
At almost every $r>0$, $\{F>r\}$ is a smooth cut and the ramps
$\chi((F-r-\delta)/\delta)$ are smooth. Along $\delta=1/(n+1)$,
the lower limit of their gradient costs is at least
$h\pi(F>r)$, since a subsequence violating this would supply a
smaller ratio. Integrating in $r$ and using $\int\chi'=1$ gives
$h\int F\,d\pi\le\int 2f_+|\nabla f|\,d\pi$. The median argument
now gives the lower bound on the invariant eigenvalue. Arbitrarily
large $h$ are impossible since a normalized test exists, so the
family is nonempty. Positivity follows from the product Haar
translation estimate and comparison by $\min w$ and $\max w$.

To identify this constant with \eqref{eq:ch3-invariant-cheeger}
one needs the smooth-boundary variation identity. The tube
approximation above gives one direction. For the reverse direction
extend the outward unit normal smoothly to a vector field $Y$ of
norm at most one, using a cutoff in the tube. Apply the divergence
theorem to $wY$ on $U$ and integration by parts to each $g_n$ on $X$.
Dominated convergence yields
$\operatorname{Per}_w(U)\le\liminf_n\int|\nabla g_n|\,d\pi$.
The formal variational argument leaves this geometric identification
as a separate obligation.

\clearpage
\section*{Local transport for the elliptic heat expansion}

We record a calculation underlying
Theorem~\ref{thm:appD-elliptic-heat-expansion}.
Let $d$ be the dimension of the closed manifold, $q$ the order of the
operator and $a=t^{1/q}$.  In a unitary frame use the phase
$e^{-2\pi i(x-y)\cdot\xi/a}$.  Conjugation of $a^q P$ by the phase
gives $p(x,\xi)+\sum_{k=1}^q a^kD_k$, where $p$ is the principal
symbol in this convention and $D_k$ acts on the spatial amplitudes.
The dependence of $D_k$ on $\xi$ is homogeneous of degree $q-k$.
For a compactly supported member $\chi$ of a partition of unity,
put $V_0(s)=e^{-sp}\chi I$ and define
\begin{equation}
 F_j(s)\equiv\sum_{k=1}^{\min(j,q)}D_k V_{j-k}(s),\qquad
 V_j(s)\equiv-\int_0^s e^{-(s-r)p}F_j(r)\,dr,\quad j\ge1.
\end{equation}
Thus $\partial_sV_j+pV_j=-F_j$.  For $W_L=\sum_{j=0}^L a^j V_j$,
collecting terms of the same degree gives the exact identity
\begin{equation}
 \left(\partial_s+p+\sum_{k=1}^q a^kD_k\right) W_L
 =a^{L+1}\sum_{k=1}^q
   \sum_{\substack{0\le j\le L\\j+k>L}}
       a^{j+k-L-1}D_kV_j .
\end{equation}
The order of the matrix factors has been retained.  The change of
variables in the integral for $V_j$ gives
$a^jV_j(s,x,a\xi)=V_j(a^q s,x,\xi)$ by induction.
Consequently one can differentiate in $s$ at fixed $a$ and set
$s=1$ afterwards.  The change of time and the Fourier measure
supply the factor $a^{-q-d}$.  The residual therefore carries the
power $t^{(L+1-d-q)/q}$.

For the leading term, assume
$\operatorname{Re}\langle v,pv\rangle\ge b\|v\|^2$ at the chosen
covector.  For any bounded perturbation $Y$ the numerical range
estimate gives $\|\exp(-sp+Y)\|\le e^{-sb+\|Y\|}$ for $s\ge0$.
Cauchy's inequality on the unit circle in each complex operator
direction, applied successively to the derivatives, gives
\begin{equation}
 \|D^n\exp(-sp)\|\le e^{-sb+n}.
\end{equation}
Indeed, on replacing $Y$ by $Y+\zeta Z$ with $|\zeta|=\|Z\|=1$,
the bound at each induction step grows by at most a factor $e$.
The real derivatives satisfy the same estimate by restriction of
scalars.  At fixed $x$, taking $b=c|\xi|^q$, $c>0$, the chain rule
and polynomial bounds on the derivatives of $p$ imply that
$\xi\mapsto\exp(-p(x,\xi))$ is a Schwartz function.

Suppose the local Fourier kernels realize these identities on the
operator domain and the remaining joint profiles $G(x,w)$ range
over a compact set of Schwartz functions.  With input coordinate
$z$, the substitution $x=z+aw$ changes the profile to $G(z+aw,w)$.
For $0<a\le1$ the linear map $w\mapsto(aw,w)$ has norm one in the
maximum product norm in positive dimension.  Hence each required
derivative is bounded by the corresponding joint derivative.
If the rescaled action on a dense set of test sections is dominated
by an integrable function and converges pointwise to the Fourier
transform of a Schwartz function taking the test section as its
value at zero, Fourier inversion gives the initial value there.
The energy inequality with the bounded residual extends this limit
to the whole Hilbert space.

In each chart the component maps $F,G$ for a unitary frame satisfy
$GF^*=\delta_{bc}I$.  For a scalar kernel operator $A$ with an
absolutely summable rank-one expansion, the trace of $F^*AG$ is
therefore $\delta_{bc}\operatorname{Tr}A$.  Evaluating the local
amplitudes on the diagonal, with the input cutoff and the inverse
coordinate density included, leaves the frequency integrals of
the diagonal entries of $V_j(1)$.  This explains the coefficient
formula and the absence of off-diagonal frame contributions.
The geometric construction of the kernel and the estimates for
its differentiated amplitudes are the additional elliptic input
in this argument.

\section*{Separated correlations and the spectral threshold}

\paragraph{A test using adjacent powers.}
Let $T_i=e^{-a_i H_i}$ on the physical space, with $H_i$ nonnegative and
self-adjoint, and let $a_i>0$ tend to zero in the prescribed order of
limits. For a fixed insertion take the centered vector $x_i$ and its
scalar energy measure $\mu_i$. Define
\begin{equation}
 C_i(t)\equiv\int e^{-tE}\,d\mu_i(E),\qquad
 F_{i,b}(t)\equiv e^{bt} C_i(t).
\end{equation}
In particular, $C_i(ja_i)=\langle x_i,T_i^j x_i\rangle$.
Suppose that for each $s>0$ the numbers
$C_i(a_i\lceil s/a_i\rceil)$ are eventually bounded. For $m>0$,
the condition $\mu_i([0,r])\to0$ for each $0\le r<m$ is equivalent
to the following assertion. For each $0\le b<m$, $K>0$ and
$\varepsilon>0$, eventually there is an integer $j\ge0$ such that
\begin{equation}
 ja_i>K,\qquad
 F_{i,b}((j+1)a_i)-F_{i,b}(ja_i)\le\varepsilon a_i .
\end{equation}
The integer may depend on the insertion and the cutoff.

Indeed, $F_{i,b}$ is convex by integration of exponentials.
For $t\ge s\ge0$, splitting the integral at $b$ gives
$F_{i,b}(t)-F_{i,b}(s)\le e^{bt}\mu_i([0,b])$.
Put $u_i=a_i\lceil(K+1)/a_i\rceil$. By convexity the slope over
$[u_i,u_i+a_i]$ is bounded above by the rise over the following
unit interval, which is at most $e^{(K+4)b}\mu_i([0,b])$ for $a_i<1$.
This proves necessity. For sufficiency fix $r<b<m$ and $t>1$.
Antitonicity and the bound at rounded time $1/2$ give $C_i(1)\le R$
eventually. Use $K=t$ and $\varepsilon=(t-1)^{-1}$. Comparison of
successive secants gives $F_{i,b}(t)\le e^b R+1$, whence
\begin{equation}
 \mu_i([0,r])\le e^{-(b-r)t}(e^bR+1).
\end{equation}
Choose $t$ first and then pass to sufficiently fine cutoffs.
The bound on separated correlations allows the norms at time zero
to diverge. A proof of the test for a total family of renormalized
Wilson insertions at one common $m$ is still required.

\paragraph{Selection of a phase.}
Let $X$ be compact with a probability $\rho$ positive on every
nonempty open set. For a finite positive measure $\sigma$ on
$[0,\infty)$ put
\begin{equation}
 D_k(\sigma)\equiv\int e^{-(k+1)E}(1-e^{-E})\,d\sigma(E)
 \qquad (k=0,1,\ldots).
\end{equation}
Suppose $D_k(\nu_i)\to\int_X D_k(\sigma_x)\,d\rho(x)$, each
integrand is continuous in $x$, and $\nu_i((0,s])\to0$ for all
$0<s<m$. Then $\sigma_x((0,m))=0$ for every $x$.

To see this, split the positive integral at $s$. Its limiting average
at $k=n$ is bounded by $e^{-ns}$ times the limiting average at zero.
For $0<r<s$, the positive part of
$D_{k+1}(\sigma_x)-e^{-r}D_k(\sigma_x)$ is bounded by
$e^{nr}D_{n+k+1}(\sigma_x)$, by restricting the difference to
$E<r$. Its integral therefore vanishes as $n\to\infty$.
Continuity and full support give the inequality at every $x$.
Iteration and restriction to $(0,b]$ for $0<b<r$ give
\begin{equation}
 e^{-nb}D_0(\sigma_x|_{(0,b]})\le D_n(\sigma_x)
 \le e^{-nr} D_0(\sigma_x).
\end{equation}
The claimed exclusion follows. These differences remove all atoms
at zero. Vacuum uniqueness, totality and a positive difference for
some insertion in the selected phase need independent justification.

\paragraph{Positive-time completion.}
For each original insertion vector $v_i$, including the normalized
vacuum, assume that $\langle v_i,T_i^{\lceil s/a_i\rceil}v_i\rangle$
is eventually bounded for every $s>0$. A bound on the centered
vectors alone leaves the vacuum coefficients uncontrolled. For fixed $t>0$,
Cauchy--Schwarz applied to the two vectors evolved for $t/2$
bounds every mixed pairing at $t$. A single ultrafilter refining the
chosen order of limits thus yields simultaneous limits of all mixed
pairings. Polarization and convexity of the positive diagonal limits
give continuity at positive times. Squeezing the diagonal samples
between two nearby positive times gives convergence for moving
times, including rounded transfer powers. This argument gives no
uniqueness across different choices of the ultrafilter.

In the completion generated by the positive-time translates, suppose
that every centered insertion passes the adjacent-power test at the
same $m>0$. Suppose also that for at least one centered insertion
and one $t>0$ the rounded diagonal at $t$ stays above a fixed
positive number. The closed-window criterion then gives the gap
on the full vacuum complement of this completion. Indeed heat
translation multiplies the scalar measure by $e^{-2sE}$, preserving
the vanishing of closed low windows. The positive witness survives
in the translated family by splitting the time as
$t/4+t/2+t/4$. Density of these translates extends the spectral
exclusion to the completed sector. Identification of this completion
with the local physical Hilbert space is an additional requirement.

For periodic spatial Wilson lattices the estimate below for centered
trace polynomials is uniform in the side length.
Write $Q_i=\sum_j|c_{ij}|\ell_{ij}$, with $\ell_{ij}$ the number
of normalized spatial plaquette insertions in a word. The stationary
action upper bound $\epsilon_i\le C/\beta_i$ and the contraction
of each intermediate time step give
$\|x_i\|^2\le 6 C Q_i^2/\beta_i$.
Thus $Q_i^2\le K\beta_i$ eventually for each fixed label suffices
for simultaneous compactness. This estimate supplies neither the
positive witness nor a common rate.

\paragraph{Calibration at fixed volume.}
For side $n\ge2$ let $\epsilon_{\beta,n}$ denote the stationary
mean of the spatial half-actions and the temporal action per spatial
link. At fixed $n$ the positive normalized vacuum varies continuously
with $\beta>0$. In fact the continuous slab kernels converge uniformly
when their coefficients converge. Compactness of the limiting kernel
operator and its simple positive top eigenvalue give convergence of
normalized positive eigenfunctions, first in square norm and then
uniformly by the eigenvalue equation. This gives continuity of the
two-slice mean. For a faithful finite-dimensional unitary representation
of a nontrivial connected compact group the strict pressure comparison
and volume-independent Haar bounds give
\begin{equation}
 \frac{1}{(B-1)\max(b_*,\beta)}
 \le\epsilon_{\beta,n}\le \frac{C}{\beta},
 \qquad B>1,\quad b_*,C>0 .
\end{equation}
Consequently every $0<e<1/((B-1)b_*)$ specifies a unique positive
coefficient at each side and
$1/((B-1)e)\le\beta\le C/e$. At the tuned marginal $u$ one may
use $e=c u^2$ for any fixed $c>0$ once $u$ is sufficiently small.
Different choices of $c$ give different physical transfers. The
identity of this stationary observable with a prescribed multiple
of $u^2$ must be derived from the bare action before using such a
calibration for Theorem~\ref{thm:ch8-YM-uv-trajectory}.

\paragraph{Finite temporal period.}
For a positive finite pair measure with the lower Boltzmann weight
absorbed, split the energy pairs into $a\le b$ and $a>b$.
Pushing forward by the absolute energy difference gives two positive
measures $\mu,\nu$. The periodic read at time $t$ has the form
$F_T(t)=L_\mu(t)+L_\nu(T-t)$, where $L$ denotes the Laplace
transform. For $u>1$,
\begin{equation}
 0\le L_\nu(u)-L_\nu(u+1)\le L_\nu(1)/(u-1)
\end{equation}
by $1-e^{-E}\le E$ and $(u-1)E\le e^{(u-1)E}$.
If $F_T(T-1)$ stays bounded as $T\to\infty$, the reverse term
therefore disappears from each fixed difference at $k+1,k+2$.
In this representation the forward low interval counts all
$a<b\le a+s$, including transitions between excited states.

\paragraph{Recovering the bare coefficient from a physical step.}
Assume that the normalized physical operator $T$ on the Haar
realization is a pure Wilson step with unknown coefficient $b$.
Write $S$ for the sum of the normalized spatial plaquette costs and
choose $y$ maximizing $S$. The identity minimizes $S$ and a one-link
configuration gives $S(y)>0$. For a real trial $t$, put
\begin{equation}
 p_t(x)\equiv\exp(V_t(x)/2),\qquad
 A_t(x)\equiv p_t(x)\Re (Tp_t)(x),\qquad
 V_t(x)\equiv t S(x)+\text{constant}.
\end{equation}
Use the unique continuous representative of the output.
Then
\begin{equation}
 b=\inf\{t\in\mathbb R:A_t(1)\le A_t(y)\}.
\end{equation}
In fact, up to a common positive scalar the response is
$F(x)\int k_b(x,z)F(z)\,d\nu(z)$, where
$F=\exp((V_t-V_b)/2)$ and $k_b$ is the strictly positive temporal
kernel with constant row integral $Z$. For $t>b$ the extrema of
$F$ occur at $1,y$ in increasing order. With $m_F,M_F$ its
extremal values, the first response is at most $m_F M_F Z$
and the second strictly greater by full support. For $t<b$
the order reverses, and equality holds for $t=b$. The input $p_t$
is gauge invariant. This argument requires a pure step in the
specified representation. Applying it at the tuned chart zero still
requires the identification described at the start of the paper.

\paragraph{A lower bound on the size of the coefficients.}
For determinant-one representations of dimension $d$, a centered
sum $x$ of normalized trace words and any invariant test $v$
dominated in modulus by the positive normalized vacuum satisfy
\begin{equation}
 |\langle v,x\rangle|\le 6(d-1) C Q/\beta .
\end{equation}
Here $Q$ counts the insertions with absolute coefficients as above.
For unit eigenvalues $u_j$ with product one, subtract the telescoping
sum for $1-\prod_j u_j$ from $\sum_j(1-u_j)$. The modulus is at most
$\sum_{k<j}|1-u_k||1-u_j|\le(d-1)\sum_j(1-\Re u_j)$.
The stationary mean plaquette estimate therefore bounds the
mean absolute deviation of one normalized trace from one by
$3(d-1)C/\beta$. Positivity of the kernel and the fixed vacuum
preserve domination on applying transfer powers. The same holds
for the adjoint trace multiplier by its pointwise norm bound.
Moving the factors onto the test in turn gives the word estimate
by summation. Removing the vacuum contribution costs at most
another copy of the bound. Consequently a pairing bounded below in
modulus by $\delta>0$ requires
$\delta\beta\le 6(d-1)C Q$. In particular $Q^2\le K\beta$
would force $\delta^2\beta\le K(6(d-1)C)^2$.

\paragraph{A test on four periodic readings.}
In the pair representation put $D_i(k)=F_i(k+1)-F_i(k+2)$,
$B_i(k)=D_i(k)-D_i(k+1)$ and
$C_i(k)=B_i(k+1)-qB_i(k)$, where $q=e^{-s}$ and $0<s<m$.
At energies $a,b$ each unit step multiplies the positive integrand
by $z=e^{a-b}$. Consequently
\begin{equation}
 C_i(k+1)-q C_i(k)=\int w_i(k+1)(1-z)^2(z-q)^2\,d\sigma_i\ge0
\end{equation}
whenever the required times lie in the period. Here $w_i$ is the
pair multiplier. Both time orientations occur in this identity.
Suppose $D_i(k)$ converges at each $k$ to the phase average $D(k)$
of the differences considered above, and the periods diverge.
For every fixed $k$ and $\varepsilon>0$, the eventual existence of
$n\ge0$ with $k+n+4$ in the period and
$C_i(k+n)\le q^n\varepsilon$ is equivalent to
$B(k+1)\le qB(k)$ in the limit. Iteration gives one direction,
and $n=0$ gives the converse.

Since $D(k)\to0$ by dominated convergence, the nondecreasing
sequence $D(k+1)-qD(k)$ tends to zero. Thus $D(k)\le q^kD(0)$.
When this holds for every $0<s<m$, the phase argument gives
the exclusion of $(0,m)$ at each phase. For a simple selected
vacuum and matched total centered insertions, this gives exclusion
on the full complement. A strictly positive selected difference
supplies a nonzero excitation. The four readings reformulate the
missing estimate. Their sign does not follow from positivity of
the pair measure.

\paragraph{A restriction on the survival of trace vectors.}
Keep a fixed faithful unitary representation of determinant one, of
dimension $d$. At the $i$th cutoff let $\Omega_i$ be the normalized
positive vacuum of the interacting Wilson step $T_i$ on a spatial
torus of side at least two, and let $x_i$ be the centered sum of
plaquette words considered above. Put
$A_i=\sum_j|c_{ij}|$, $Q_i=\sum_j|c_{ij}|\ell_{ij}$ and
$D=6(d-1)C$. Here $\ell_{ij}$ counts insertions, and all waits in
a word may vary. For every nonnegative integer $k_i$ and every
gauge-invariant test $z_i$ with $|z_i|\le\Omega_i$ almost everywhere,
\begin{equation}
 |\langle z_i,T_i^{k_i}x_i\rangle|\le D Q_i/\beta_i,
 \qquad \|x_i\|^2\le D A_i Q_i/\beta_i .
\end{equation}
Indeed, $T_i^{k_i}z_i$ is still dominated by $\Omega_i$, which gives
the first inequality by symmetry. Each individual word applied to
the vacuum satisfies the same domination, by induction using the
pointwise bound on the normalized trace. In the first slot of
$\langle x_i,x_i\rangle$ the vacuum subtraction drops out. Expansion
of the sum in that slot gives the second inequality. In particular,
$A_iQ_i=o(\beta_i)$ precludes survival.

Suppose that $\beta_i\to\infty$ and that $Q_i^2\le K\beta_i$
eventually for the fixed label considered. Then all the mixed
pairings above tend to zero. If $w_i=T_i^{k_i}x_i$ and
$\|w_i\|^2\ge\delta>0$ eventually, each such family $z_i$ satisfies,
for each finite $M$, eventually
\begin{equation}
 \inf_{|c|\le M}\|w_i-cz_i\|^2\ge\delta/2 \qquad (M\ge0).
\end{equation}
This follows by expanding the square. Mixed convergence to zero by
itself permits loss of norm.

More precisely, suppose the pairings with a family $z_{i,p}$ of
these tests converge to $\langle u_p,y\rangle$ in one Hilbert space
and the $u_p$ have dense linear span. Then $y=0$. Suppose in addition
that $\|w_i\|^2\to\|y\|^2$. For $k_i a_i\le R$ eventually, the
spectral measure of $x_i$ satisfies, at every finite $b\ge0$,
\begin{equation}
 \mu_i([0,b])\le e^{2Rb}\|w_i\|^2\longrightarrow0 .
\end{equation}
Indeed, the spectral multiplier in the squared norm is
$e^{-2 k_i a_i E}$. If the two matching assertions hold for
every fixed label and every wait $k_i=\lceil s/a_i\rceil$ with
$s>0$, there is no surviving centered heat diagonal in this family.
For fixed $t>0$ and $a_i<t/4$,
\begin{equation}
 \langle x_i,T_i^{\lceil t/a_i\rceil}x_i\rangle
 \le \|T_i^{\lceil t/(4a_i)\rceil}x_i\|^2
\end{equation}
by monotonicity in the physical time. Thus exclusion of finite
energy intervals for these vectors can accompany collapse of
the whole tested sector. The matching and totality hypotheses
remain to be verified in any proposed realization.

\paragraph{From a smeared connected moment to an ordered heat word.}
For a compact strictly time-ordered tuple with nonzero connected
Euclidean moment, the following sufficient matching condition can
be imposed on ordinary submoments. For each refinement $k$, take
$k+1$ weighted tests in each slot, absorbing the quadrature weights
in the tests. Every selection has strictly increasing positive times.
Use the same tests in all subwords, with time gaps recomputed on
the retained slots. For each nonempty set of slots $b$ require
\begin{equation}
 S_b=\lim_{k\to\infty}\lim_{i\to\infty}
 \sum_{q\in\{0,\ldots,k\}^{b}} H_{i,k}(b,q),
\end{equation}
where $H_{i,k}$ is the ordinary cutoff heat moment. Both limits
are required in this order. Then for at least one fixed refinement
and selection of nodes the full connected heat word fails to tend
to zero as the cutoff is removed. To see this, expand the cumulant
over partitions. Every slot occurs in exactly one block, so summing
that slot changes only its own block in each product. The cumulant
of the quadrature moments equals the sum of the selected cumulants.
If each selected cumulant tended to zero, the finite sum would
tend to zero for each $k$. Continuity of the cumulant polynomial
at each of the two limits would give a zero connected Euclidean
moment. The required quadrature convergence for renormalized
Wilson insertions is an additional analytic problem.

\section*{The gap on the cyclic space of local Wilson observables}

We give a conditional spectral conclusion for a specified family of local
observables. It is useful when modes of very small energy may exist outside
the sector detected by those observables. It leaves the reconstruction of
the full relativistic field theory in Theorems~\ref{thm:conditional-main}
and~\ref{thm:main-construction} as a separate question.

\paragraph{The stationary cutoff.}
Fix a nontrivial compact connected second countable Hausdorff gauge group
with probability Haar measure and a continuous faithful finite-dimensional
unitary representation. In the application take the specified simple group
and Wilson representation. Use three periodic spatial directions and the
two-sided stationary time direction. Write $i=(n,k)$ and put
\begin{equation}
 a_i=A L^{-h_n},\qquad A>0,\quad L>1,\quad h_n\longrightarrow\infty,
 \qquad N_{n,k}\geq 2,\quad \lim_{k\to\infty}N_{n,k}=\infty .
\end{equation}
Here $h_n$ are natural depths, $N_{n,k}$ is the side count and $\beta_n>0$ is fixed as $k$ varies.
The physical side tends to infinity for each $n$. All limits below use
the selected indices. An eventual assertion holds for all sufficiently
large $n$ and, for each such $n$, all sufficiently large $k$, with the
inner bound allowed to depend on $n$. Successive limits, when they exist,
imply this convergence by the triangle inequality. This convention does
not require limits at each intermediate depth.

Use the isotropic Wilson slab with the spatial plaquette constant
subtracted, normalized by its operator norm and restricted to the
gauge-invariant subspace of product Haar $L^2$ on the spatial links.
Write $T_i$ for this transfer, $\omega_i$ for the positive unit ground
state and $B_i=-a_i^{-1}\log T_i$ for its physical generator. The
unrestricted slab is used for the ground-state transform. With Haar
measure $\nu_i$, unnormalized kernel $K_i$ and top eigenvalue $\lambda_i$,
the stationary slice density and transition are
\begin{equation}
 \omega_i^2\,d\nu_i,\qquad
 p_i(u,dv)=\frac{K_i(u,v)\omega_i(v)}{\lambda_i\omega_i(u)}\,d\nu_i(v).
\end{equation}
The eigenvalue equation normalizes the rows and symmetry gives detailed
balance. Denote the resulting two-sided law by $Q_i$. Thus the temporal
state has been fixed before either spatial or mesh limits. A finite
periodic time law would require a separate passage to this state.

\paragraph{The matched observables.}
Use a finite-dimensional complex inner-product space of components and an
antiunitary $j$ for reflection. Take $j$ involutive for the physical
reflection. Let $S_d$ be continuous complex multilinear forms on tuples
of Schwartz tests on $\mathbb R^4$. A word $x$ consists of compactly
supported tests in strictly ordered, disjoint positive time intervals.
Include the empty word $e$. Reflection $\theta$ reverses the order and
applies time reflection and $j$ in every slot. Write
\begin{equation}
 M_{xy}(t)=S_{|x|+|y|}(\theta x,\tau_t y),\qquad
 (\tau_t f)(u)=f(u-t e_0).
\end{equation}
Specify a bounded measurable future cylinder $F_{i,x}$ for each label,
invariant under simultaneous spatial gauge changes, with $F_{i,e}=1$.
Bounds, coefficients and time extents may depend on the cutoff and label.
For the physical application these are the chosen renormalized insertions,
including their smearing, mixing and normalization. Put
\begin{equation}
 v_{i,x}=\omega_i\,\mathbb E_{Q_i}(F_{i,x}\mid Y_0).
\end{equation}
The conditional expectation is represented by integration over the strict
future of $Y_0$. Equivariance of this transition and invariance of the
ground state give an invariant vector, and $v_{i,e}=\omega_i$. Write
$\mathcal R_i(F,G)$ for the integral under $Q_i$ of the conjugate of
$F$ on the reflected half path times $G$ on the forward half path.
With $\sigma$ the unit forward shift, conditioning on the common site gives
\begin{equation}
 \mathcal R_i(F_{i,x},\sigma^r F_{i,y})
   =\langle v_{i,x},T_i^r v_{i,y}\rangle,\qquad r\in\mathbb N_0 .
\end{equation}
Indeed the two half paths are conditionally independent, a shift of the
right cylinder applies the transition once to its conditional expectation,
and multiplication by $\omega_i$ conjugates the transition to the
normalized slab. Iteration gives the identity for every $r$.

The matching assumption is the following limit for every pair, including
pairs with $e$, at each strictly positive rational physical separation $q$,
\begin{equation}
 \lim_i\mathcal R_i(F_{i,x},\sigma^{\lceil q/a_i\rceil} F_{i,y})=M_{xy}(q).
 \tag{L1}
\end{equation}
The same argument works for specified invariant cutoff vectors with the
transfer matrix element in place of the integral and with the same unit
condition. A match of a different regularized observable family does not
establish (L1).

\paragraph{Conditional spectral assertion.}
Under (L1), the reflected form on the linear span of the ordered words is
positive. Complete its quotient by the null space and denote the word
classes by $\Phi_x$. The unit is $\Omega=\Phi_e$ and positive time
translation is generated there by a nonnegative self-adjoint $H$.
There is a countable family $C$ of the original words, including $e$,
such that $w_x=\Phi_x-\langle\Omega,\Phi_x\rangle\Omega$ for $x\in C$
span $\Omega^\perp$ after closure. Define
\begin{equation}
 x_i=v_{i,x}-\langle\omega_i,v_{i,x}\rangle\omega_i,\qquad
 \mu_{i,x}(D)=\|E_{B_i}(D)x_i\|^2 .
\end{equation}
Suppose there is a common physical energy $m>0$ such that for each
$x\in C$ there are $0\leq b_{x,l}<m$ tending to $m$ and
\begin{equation}
 \text{for each $l$ and $\epsilon>0$, frequently }
 \mu_{i,x}([0,b_{x,l}])<\epsilon .
 \tag{L2}
\end{equation}
Frequently means that every eventual set contains such an index. For
these indices it means that there are arbitrarily large $n$, each with
arbitrarily large $k$ meeting the inequality. The favorable indices can
depend on $x,l,\epsilon$. Under (L1), (L2) is equivalent to convergence
to zero of the masses on every $[0,b]$, $0\leq b<m$, for these words.

Then $\ker H=\mathbb C\Omega$, its orthogonal projection is
$|\Omega\rangle\langle\Omega|$, and
\begin{equation}
 E_H([0,b])\big|_{\Omega^\perp}=0\quad(0\leq b<m),\qquad
 \operatorname{spec}(H|_{\Omega^\perp})\subset[m,\infty).
\end{equation}
In particular the full spectrum lies in $\{0\}\cup[m,\infty)$.
For $z\in\operatorname{Dom} H$ the energy form is bounded below by
$m\|z-\langle\Omega,z\rangle\Omega\|^2$. On the complement the inverse
has norm at most $1/m$ and the heat semigroup has norm at most $e^{-mt}$.
The further condition
\begin{equation}
 \operatorname{Re} M_{xx}(0)>|M_{ex}(0)|^2
 \quad\text{for some word }x
 \tag{L3}
\end{equation}
is equivalent to $\Omega^\perp\ne\{0\}$. In this case the positive spectrum
is nonempty and has a finite least point at least $m$. This assertion
allows continuous spectrum at the threshold.

\paragraph{Proof of the matching and time action.}
For each $\delta>0$ choose a positive rational $q<\delta$.
For all sufficiently small spacings the rounded time at $q$ is below
$\delta$. Monotonicity of the diagonal heat pairing and (L1) therefore
bound the diagonals at all times at least $\delta$ separately for each
word. Cauchy--Schwarz after splitting the heat time bounds each mixed
pairing. On any compact subinterval of the positive half-line one may
reserve a fixed positive damping at each end. The remaining heat operators
are equicontinuous there by the spectral bound on $E e^{-sE}$ for
$s$ bounded away from zero. Hence rounding does not change the limit.
Every refining ultrafilter gives the same continuous limit by equality
on positive rationals and continuity of $M$. Thus for every $t>0$,
\begin{equation}
 \langle v_{i,x},e^{-tB_i}v_{i,y}\rangle\longrightarrow M_{xy}(t).
\end{equation}
Use simultaneous linear combinations of the word and its chosen
representatives at each cutoff. The argument requires no map from a
limiting null class back to an individual cutoff space. Positive-time
diagonal positivity passes to the limit and then to zero by continuity
of the prescribed forms. Symmetry passes to the limit in the same way.
On the ordered span let $Q$ be the resulting reflected form. Symmetry
and the translation law give
\begin{equation}
 Q(\tau_t u,\tau_t u)=Q(u,\tau_{2t}u)\leq Q(u,u).
\end{equation}
For $t>0$ compare the cutoff diagonal at $2t$ with that at $0<s<2t$,
take the cutoff limit first and then let $s$ decrease to zero.
This proves descent through the null space. The contractions extend to
a strongly continuous self-adjoint semigroup by continuity on the dense
span. Its generator is the asserted $H$. The constant empty-word
readings give $\|\Omega\|=1$ and $H\Omega=0$. In particular mixed
readings with $e$ give convergence of the centering coefficients, so
\begin{equation}
 f_{i,x}(t)=\int e^{-tE}\,d\mu_{i,x}(E)
 \longrightarrow f_x(t)=\langle w_x,e^{-tH}w_x\rangle
 \quad(t>0).
\end{equation}
Separability follows from second countability of the finite products of
test spaces and continuity of the class map at each arity. Select a
countable subset with dense linear span and adjoin $e$. Applying the
bounded projection off the unit line gives the claimed centered density.

\paragraph{Proof of the spectral assertion.}
Fix $x$, one tested threshold $b$, and $0<s<t$. Splitting the scalar
spectral integral gives
\begin{equation}
 f_{i,x}(t)\leq \mu_{i,x}([0,b])+e^{-(t-s)b} f_{i,x}(s).
\end{equation}
Both heat terms converge on the same indices. Taking the inequality
where the first term is less than $\epsilon$, and letting $\epsilon$
decrease to zero, gives $f_x(t)\leq e^{-(t-s)b} f_x(s)$.
Consequently $f_x(t)\leq\|w_x\|^2 e^{-bt}$ on letting $s$ decrease to
zero. For $0\leq r<b$,
\begin{equation}
 \limsup_i\mu_{i,x}([0,r])\leq e^{tr} f_x(t)
 \leq \|w_x\|^2 e^{-(b-r)t}.
\end{equation}
Arbitrarily large physical times give convergence to zero. Taking $b$
from the cofinal sequence proves the asserted equivalence of cutoff tests.
The continuum mass $\|E_H([0,r])w_x\|^2$ has the same upper bound.
The kernel of each bounded projection is closed, so the projection
vanishes on the whole complement. Inclusion of zero excludes every
additional vacuum there. The spectral theorem gives the operator bounds.
In particular the multiplier $E^{-1}$ on $[m,\infty)$, extended by zero
at the vacuum, has norm at most $1/m$. On the complement its range lies
in the operator domain and both inverse identities follow by multiplication.
Conversely these spectral conclusions on the complement give the same
estimate with $m$ in place of $b$, hence the cutoff test under (L1). This converse applies to every matched word,
so a change of countable generating set requires no further estimate.
One may take $b_l=m-m/(l+2)$ for all words. No estimate at $m$ is needed.

\paragraph{Survival and identification.}
The difference in (L3) is exactly $\|w_x\|^2$. A strict decrease of
$\operatorname{Re} M_{xx}$ between any two positive times suffices.
For an involutive reflection and symmetric, rotation and time translation
covariant moments, a nonzero truncated moment of order at least three on
pairwise disjoint supports also suffices. Localize, rotate and order a
compact witness. If every one-field packet lay on the unit line,
splitting just after the first slot would factor its moment from the
remaining slots. Move the split to the reflection plane and use the
involution on the first slot. Repeating on the ordered subtuples gives
the product of singleton moments for every block. The partition recursion
would then annihilate the truncated witness. This argument does not
identify all real-time truncated distributions.

Suppose a second cyclic realization with nonnegative self-adjoint
generator has the same mixed matrix elements at positive rational
separations. Strong continuity gives the same Gram matrix at zero.
The resulting isometry extends uniquely to a unitary by cyclicity.
Equality of the mixed matrices on the dense span intertwines the heat
operators at every positive time. Differentiation at zero transports
the full generator graph, including its domain. Thus the same physical
gap holds there. If the strongly continuous unitary representation of translations has
the specified time subgroup and boost covariance, every nonzero joint
spectral point satisfies $p^0\geq\sqrt{m^2+|\mathbf p|^2}$.

For clarity, positive separations also identify the matrix elements of
$a_i^{-1}(T_i^r-T_i^{r+1})$ with those of $He^{-tH}$ in the limit,
where $r=\lceil t/a_i\rceil$. After reserving a smaller damping time the
diagonal secants are squeezed by the corresponding fixed secants of
the convex limiting heat function. Polarization gives the mixed case.
Every compact ordered packet can be shifted back a small positive time
inside the ordered region. Its class therefore belongs to the generator
domain, and the translated span is a graph core by heat regularization.
This time generator calculation alone supplies no local stress tensor.

The actual bare action at the chosen tuning, its renormalized local
cylinders, their convergence in (L1), and the common dynamical estimate
(L2) require independent verification. One needs (L3) only in the absence
of a nontriviality witness for this same space. The argument establishes
neither full spacetime reconstruction nor the identification of an
arbitrary limiting family with pure Yang--Mills theory.

\paragraph{Choosing the tested family in advance.}
In fact one can fix a single countable $C$ before choosing $j$ or $S$,
and impose both (L1) and (L2) only on this $C$. In (L1) require every
pair in $C\times C$. The conclusions concern the completion of the full
ordered span. The convergence assertions for the originally specified
cutoff cylinders then concern only $C$.

For each arity choose a countable dense subset of the space of admissible
packets with its relative Schwartz topology. Take the union and adjoin
$e$. At fixed arity the reflected Gram matrix is continuous in both
tuples. Applying this to the four terms in the squared norm of a difference
shows that the class map is continuous. Thus $C$ has dense span for every
positive reflected form arising here. Choose approximants $r_x(j)$
in $C$ of the same arity tending to each packet $x$, constant for $x\in C$.
At each fixed $t$ the mixed moments for $r_x(j),r_y(k)$ tend jointly to
$M_{xy}(t)$ as $j,k$ tend independently to infinity.

Enumerate $C$ and the rational times. At $i=(n,k)$ take the largest
$s\leq n$ for which every pair and every positive time among the first
$s+1$ entries have error below $1/(s+1)$ in (L1), taking $s=0$ if
there is no such stage. For any fixed positive stage, its finitely many
inequalities hold eventually, so $s$ tends to infinity. For $x\notin C$
use the approximant with largest index at most $s$ lying among those
entries of $C$, using $r_x(0)$ if necessary. Each fixed approximant is
eventually eligible. Keep every label in $C$ unchanged. This choice is
independent of the time at which the pairing is read. For each fixed
pair and rational time the approximation error tends to zero by joint
continuity, and the remaining cutoff error tends to zero by the stage
inequality. This gives (L1) on all packets with the newly chosen
representatives. It changes no cutoff index. All centered spectral
measures on $C$ are exactly the original ones, so the same proof with
this fixed dense family gives the assertion. No uniform bound on the
dependence of the cutoff insertion on the test function has been used.

\acknowledgments
This work builds upon our previous research on the mass gap in Yang–Mills theory and was developed through iterative discussions with AI tools over an extended period. Although several theorems and proofs were developed through this collaborative process between the authors and AI tools, the present working revision includes open arguments, identified explicitly in the text. AI tools were also used extensively in drafting, refining, and presenting these results. We would also like to thank Samuel L. Braunstein and Zhi-Wei Wang for their comments on the earlier version of the paper, and their help in refining some of the results. 

\paragraph{Funding.} The authors received no funding for this work.
\paragraph{Competing interests.} The authors declare no competing interests.
\paragraph{Data availability.} No datasets were generated or analysed in this theoretical study.

\begingroup
\let\arxOriginalBibsection\bibsection
\renewcommand{\bibsection}{\arxOriginalBibsection\hypertarget{reference-list.main}{}\hypertarget{reference-list.additional}{}\bookmark[level=0,dest=reference-list.main]{References}}

\endgroup


\begin{thebibliography}{999}
\bibitem{r1}
C.N. Yang and R.L. Mills, \textit{Conservation of isotopic spin and isotopic gauge invariance}, \textit{Phys. Rev.} \textbf{96} (1954) 191. \url{https://doi.org/10.1103/PhysRev.96.191}

\bibitem{r2}
G. 't Hooft and M. Veltman, \textit{Regularization and renormalization of gauge fields}, \textit{Nucl. Phys. B} \textbf{44} (1972) 189-213. \url{https://doi.org/10.1016/0550-3213(72)90279-9}

\bibitem{r3}
D.J. Gross and F. Wilczek, \textit{Ultraviolet behavior of Non-Abelian gauge theories}, \textit{Phys. Rev. Lett.} \textbf{30} (1973) 1343. \url{https://doi.org/10.1103/PhysRevLett.30.1343}

\bibitem{r4}
H.D. Politzer, \textit{Reliable perturbative results for strong interactions?}, \textit{Phys. Rev. Lett.} \textbf{30} (1973) 1346. \url{https://doi.org/10.1103/PhysRevLett.30.1346}

\bibitem{r5}
A. Jaffe and E. Witten, \textit{Quantum Yang-Mills theory}, in \textit{The Millennium Prize Problems}, Clay Mathematics Institute and American Mathematical Society (2006), pp. 129-152. \href{https://www.claymath.org/wp-content/uploads/2022/06/yangmills.pdf}{Clay Mathematics Institute}.

\bibitem{r6}
S. Chatterjee, \textit{Yang-Mills for probabilists}, in \textit{Probability and Analysis in Interacting Physical Systems}, P. Friz, W. König, C. Mukherjee and S. Olla, eds., vol. 283 of \textit{Springer Proceedings in Mathematics \& Statistics}, (Cham), pp. 1-16, Springer (2019). \url{https://doi.org/10.1007/978-3-030-15338-0_1}

\bibitem{r7}
K.G. Wilson, \textit{Confinement of quarks}, \textit{Phys. Rev. D} \textbf{10} (1974) 2445. \url{https://doi.org/10.1103/PhysRevD.10.2445}

\bibitem{r8}
K. Osterwalder and R. Schrader, \textit{Axioms for Euclidean Green's functions}, \textit{Commun. Math. Phys.} \textbf{31} (1973) 83. \url{https://doi.org/10.1007/BF01645738}

\bibitem{r9}
K. Osterwalder and R. Schrader, \textit{Axioms for Euclidean Green's functions. II}, \textit{Commun. Math. Phys.} \textbf{42} (1975) 281. \url{https://doi.org/10.1007/BF01608978}

\bibitem{r10}
J. Glimm and A. Jaffe, \textit{Quantum Physics: A Functional Integral Point of View}, Springer, New York, second ed. (1987). \url{https://doi.org/10.1007/978-1-4612-4728-9}

\bibitem{r15}
T. Ba\l{}aban, \textit{Renormalization group approach to lattice gauge field theories. I. generation of effective actions in a small field approximation and a coupling constant renormalization in four dimensions}, \textit{Commun. Math. Phys.} \textbf{109} (1987) 249. \url{https://doi.org/10.1007/BF01215223}

\bibitem{r16}
T. Ba\l{}aban, \textit{Convergent renormalization expansions for lattice gauge theories}, \textit{Commun. Math. Phys.} \textbf{119} (1988) 243. \url{https://doi.org/10.1007/BF01217741}

\bibitem{r17}
T. Ba\l{}aban, \textit{Large field renormalization. II. localization, exponentiation, and bounds for the} $R$ \textit{operation}, \textit{Commun. Math. Phys.} \textbf{122} (1989) 355. \url{https://doi.org/10.1007/BF01238433}

\bibitem{r18}
J. Magnen, V. Rivasseau and R. Sénéor, \textit{Construction of} $YM_4$ \textit{with an infrared cutoff}, \textit{Commun. Math. Phys.} \textbf{155} (1993) 325-383. \url{https://doi.org/10.1007/BF02097397}

\bibitem{r31}
M. Faizal and A. Shabir, \textit{Reflection positivity and a finite-}$a$ \textit{strong-coupling gap in lattice} $SU(N)$ \textit{Yang-Mills: Part (1)}, \textit{Int. J. Geom. Methods Mod. Phys.} \textbf{24} (2027) 2650114. \url{https://doi.org/10.1142/S0219887826501148}

\bibitem{r32}
M. Faizal and A. Shabir, \textit{Reflection-positive renormalization and the persistence of the mass gap in lattice} $SU(N)$ \textit{Yang-Mills: Part (2)}, \textit{Int. J. Geom. Methods Mod. Phys.} \textbf{24} (2027) 2650113. \url{https://doi.org/10.1142/S0219887826501136}

\bibitem{r33}
M. Faizal and A. Shabir, \textit{Reflection-positive continuum reconstruction of} $SU(N)$ \textit{Yang-Mills theory with a nonzero mass gap: Part (3)}, \textit{Int. J. Geom. Methods Mod. Phys.} \textbf{24} (2027) 2650112. \url{https://doi.org/10.1142/S0219887826501124}

\bibitem{r34}
M. Faizal and A. Shabir, \textit{Uniqueness and universality of the continuum limit in 4D} $SU(N)$ \textit{Yang-Mills: Part (4)}, \textit{Int. J. Geom. Methods Mod. Phys.} \textbf{24} (2027) 2650111. \url{https://doi.org/10.1142/S0219887826501112}

\bibitem{r35}
M. Faizal and A. Shabir, \textit{Reflection-positive construction of a four-dimensional} $SU(N)$ \textit{Yang-Mills theory with mass gap and confinement}, \textit{Fortschr. Phys.} \textbf{74} (2026) e70097. \url{https://doi.org/10.1002/prop.70097} [\href{https://arxiv.org/abs/2606.19362}{arXiv:2606.19362}].

\bibitem{r11}
M. Lüscher, \textit{Construction of a selfadjoint, strictly positive transfer matrix for Euclidean lattice gauge theories}, \textit{Commun. Math. Phys.} \textbf{54} (1977) 283. \url{https://doi.org/10.1007/BF01614090}

\bibitem{r12}
K. Osterwalder and E. Seiler, \textit{Gauge field theories on a lattice}, \textit{Ann. Phys.} \textbf{110} (1978) 440. \url{https://doi.org/10.1016/0003-4916(78)90039-8}

\bibitem{r36}
P. Menotti and A. Pelissetto, \textit{General proof of Osterwalder-Schrader positivity for the Wilson action}, \textit{Commun. Math. Phys.} \textbf{113} (1987) 369. \url{https://doi.org/10.1007/BF01221251}

\bibitem{r13}
E. Seiler, \textit{Gauge Theories as a Problem of Constructive Quantum Field Theory and Statistical Mechanics}, vol. 159 of \textit{Lecture Notes in Physics}, Springer-Verlag, Berlin (1982). \url{https://doi.org/10.1007/3-540-11559-5}

\bibitem{r54}
G. Münster, \textit{Strong coupling expansions for the mass gap in lattice gauge theories}, \textit{Nucl. Phys. B} \textbf{190} (1981) 439. \url{https://doi.org/10.1016/0550-3213(81)90570-8}

\bibitem{r55}
R. Kotecký and D. Preiss, \textit{Cluster expansion for abstract polymer models}, \textit{Commun. Math. Phys.} \textbf{103} (1986) 491. \url{https://doi.org/10.1007/BF01211762}

\bibitem{r27}
T. Ba\l{}aban, \textit{Renormalization group approach to lattice gauge field theories. II. cluster expansions}, \textit{Commun. Math. Phys.} \textbf{116} (1988) 1. \url{https://doi.org/10.1007/BF01239022}

\bibitem{r67}
T. Ba\l{}aban, \textit{Large field renormalization. I. the basic step of the} $R$ \textit{operation}, \textit{Commun. Math. Phys.} \textbf{122} (1989) 175. \url{https://doi.org/10.1007/BF01257412}

\bibitem{r74}
L.E. Payne and H.F. Weinberger, \textit{An optimal Poincaré inequality for convex domains}, \textit{Archive for Rational Mechanics and Analysis} \textbf{5} (1960) 286. \url{https://doi.org/10.1007/BF00252910}

\bibitem{r75}
M. Bebendorf, \textit{A note on the Poincaré inequality for convex domains}, \textit{Zeitschrift für Analysis und ihre Anwendungen} \textbf{22} (2003) 751. \url{https://doi.org/10.4171/ZAA/1170}

\bibitem{r79}
G.F. Lawler and A.D. Sokal, \textit{Bounds on the} $L^2$ \textit{spectrum for Markov chains and Markov processes: A generalization of Cheeger's inequality}, \textit{Trans. Am. Math. Soc.} \textbf{309} (1988) 557. \url{https://doi.org/10.1090/S0002-9947-1988-0930082-9}

\bibitem{r77}
N. Madras and D. Randall, \textit{Markov chain decomposition for convergence rate analysis}, \textit{The Annals of Applied Probability} \textbf{12} (2002) 581. \url{https://doi.org/10.1214/aoap/1026915617}

\bibitem{r78}
M. Jerrum, J.-B. Son, P. Tetali and E. Vigoda, \textit{Elementary bounds on Poincaré and log-Sobolev constants for decomposable Markov chains}, \textit{The Annals of Applied Probability} \textbf{14} (2004) 1741. \url{https://doi.org/10.1214/105051604000000639}

\bibitem{r80}
H.L. Cycon, R.G. Froese, W. Kirsch and B. Simon, \textit{Schrödinger Operators: With Application to Quantum Mechanics and Global Geometry}, Texts and Monographs in Physics, Springer, Berlin (1987). \url{https://doi.org/10.1007/978-3-540-77522-5}

\bibitem{r81}
V. Bach, T. Chen, J. Fröhlich and I.M. Sigal, \textit{Smooth Feshbach map and operator-theoretic renormalization group methods}, \textit{Journal of Functional Analysis} \textbf{203} (2003) 44. \url{https://doi.org/10.1016/S0022-1236(03)00057-0}

\bibitem{r82}
M. Griesemer and D. Hasler, \textit{On the smooth Feshbach-Schur map}, \textit{Journal of Functional Analysis} \textbf{254} (2008) 2329. \url{https://doi.org/10.1016/j.jfa.2008.01.015}

\bibitem{r21}
K. Kuwae and T. Shioya, \textit{Convergence of spectral structures: A functional analytic theory and its applications to spectral geometry}, \textit{Commun. Anal. Geom.} \textbf{11} (2003) 599. \url{https://doi.org/10.4310/CAG.2003.v11.n4.a1}

\bibitem{r23}
R.F. Streater and A.S. Wightman, \textit{PCT, Spin and Statistics, and All That}, Princeton University Press, revised ed. (2000).

\bibitem{r20}
U. Mosco, \textit{Convergence of convex sets and of solutions of variational inequalities}, \textit{Adv. Math.} \textbf{3} (1969) 510. \url{https://doi.org/10.1016/0001-8708(69)90009-7}

\bibitem{WilsonKogut1974}
K.G.~Wilson and J.~Kogut, \emph{The renormalization group and the $\epsilon$
  expansion}, \href{https://doi.org/10.1016/0370-1573(74)90023-4}{\emph{Physics
  Reports} {\bfseries 12} (1974) 75}.

\bibitem{Singer1978}
I.M.~Singer, \emph{Some remarks on the {{Gribov}} ambiguity},
  \href{https://doi.org/10.1007/BF01609471}{\emph{Communications in
  Mathematical Physics} {\bfseries 60} (1978) 7}.

\bibitem{Glaser1974}
V.~Glaser, \emph{On the equivalence of the {{Euclidean}} and
  {{Wightman}} formulation of field theory},
  \href{https://doi.org/10.1007/BF01645941}{\emph{Communications in
  Mathematical Physics} {\bfseries 37} (1974) 257}.

\bibitem{Klein1978}
A.~Klein, \emph{The semigroup characterization of
  {{Osterwalder-Schrader}} path spaces and the construction of
  {{Euclidean}} fields},
  \href{https://doi.org/10.1016/0022-1236(78)90009-5}{\emph{Journal of
  Functional Analysis} {\bfseries 27} (1978) 277}.

\bibitem{Nelson1959}
E.~Nelson, \emph{Analytic vectors},
  \href{https://doi.org/10.2307/1970331}{\emph{Annals of Mathematics}
  {\bfseries 70} (1959) 572}.

\bibitem{DriesslerSummersWichmann1986}
W.~Driessler, S.J.~Summers and E.H.~Wichmann, \emph{On the connection between
  quantum fields and von neumann algebras of local operators},
  \href{https://doi.org/10.1007/BF01212341}{\emph{Communications in
  Mathematical Physics} {\bfseries 105} (1986) 49}.

\bibitem{BGM2004}
D.C.~Brydges, G.~Guadagni and P.K.~Mitter, \emph{Finite range decomposition of
  {{Gaussian}} processes},
  \href{https://doi.org/10.1023/B:JOSS.0000019818.81237.66}{\emph{Journal of
  Statistical Physics} {\bfseries 115} (2004) 415}.

\bibitem{Bauerschmidt2013}
R.~Bauerschmidt, \emph{A simple method for finite range decomposition of
  quadratic forms and {{Gaussian}} fields},
  \href{https://doi.org/10.1007/s00440-012-0471-y}{\emph{Probability Theory and
  Related Fields} {\bfseries 157} (2013) 817}.

\bibitem{Davies1989}
E.B.~Davies, \emph{Heat Kernels and Spectral Theory}, vol.~92 of
  \emph{Cambridge Tracts in Mathematics}, Cambridge University Press, Cambridge
  (1989),
  \href{https://doi.org/10.1017/CBO9780511566158}{10.1017/CBO9780511566158}.

\bibitem{BrockerTomDieck1985}
T.~Br{\"o}cker and T.~tom Dieck, \emph{Representations of Compact
  {{Lie}} Groups}, vol.~98 of \emph{Graduate Texts in
  Mathematics}, Springer-Verlag, New York (1985),
  \href{https://doi.org/10.1007/978-3-662-12918-0}{10.1007/978-3-662-12918-0}.

\bibitem{Georgii2011}
H.-O.~Georgii, \emph{{{Gibbs}} Measures and Phase Transitions},
  vol.~9 of \emph{De Gruyter Studies in Mathematics}, De Gruyter, Berlin,
  second~ed. (2011),
  \href{https://doi.org/10.1515/9783110250329}{10.1515/9783110250329}.

\bibitem{Palais1961}
R.S.~Palais, \emph{On the existence of slices for actions of non-compact
  {{Lie}} groups},
  \href{https://doi.org/10.2307/1970335}{\emph{Annals of Mathematics}
  {\bfseries 73} (1961) 295}.

\bibitem{Bredon1972}
G.E.~Bredon, \emph{Introduction to Compact Transformation Groups}, vol.~46 of
  \emph{Pure and Applied Mathematics}, Academic Press, New York (1972).

\bibitem{KondrackiRogulski1986}
W.~Kondracki and J.S.~Rogulski, \emph{On the Stratification of the Orbit Space
  for the Action of Automorphisms on Connections}, vol.~250 of
  \emph{Dissertationes Mathematicae}, Pa{\'n}stwowe Wydawnictwo Naukowe, Warsaw
  (1986).

\bibitem{GolubPereyra1973}
G.H.~Golub and V.~Pereyra, \emph{The differentiation of pseudo-inverses and
  nonlinear least squares problems whose variables separate},
  \href{https://doi.org/10.1137/0710036}{\emph{SIAM Journal on Numerical
  Analysis} {\bfseries 10} (1973) 413}.

\bibitem{Kato1995}
T.~Kato, \emph{Perturbation Theory for Linear Operators}, Classics in
  Mathematics, Springer-Verlag, Berlin (1995),
  \href{https://doi.org/10.1007/978-3-642-66282-9}{10.1007/978-3-642-66282-9}.

\bibitem{Schwarz1975}
G.W.~Schwarz, \emph{Smooth functions invariant under the action of a compact
  {{Lie}} group},
  \href{https://doi.org/10.1016/0040-9383(75)90036-1}{\emph{Topology}
  {\bfseries 14} (1975) 63}.

\bibitem{FukushimaOshimaTakeda2011}
M.~Fukushima, Y.~Oshima and M.~Takeda, \emph{{{Dirichlet}} Forms
  and Symmetric {{Markov}} Processes}, vol.~19 of \emph{De Gruyter
  Studies in Mathematics}, De Gruyter, Berlin, second revised and extended~ed.
  (2011), \href{https://doi.org/10.1515/9783110218091}{10.1515/9783110218091}.

\bibitem{ReedSimonI1980}
M.~Reed and B.~Simon, \emph{Methods of Modern Mathematical Physics. I:
  Functional Analysis}, Academic Press, New York, revised and enlarged~ed.
  (1980).

\bibitem{EvansGariepy2015}
L.C.~Evans and R.F.~Gariepy, \emph{Measure Theory and Fine Properties of
  Functions}, Textbooks in Mathematics, CRC Press, Boca Raton, FL, revised~ed.
  (2015), \href{https://doi.org/10.1201/b18333}{10.1201/b18333}.

\bibitem{Cheeger1970}
J.~Cheeger, \emph{A lower bound for the smallest eigenvalue of the
  {{Laplacian}}},  in \emph{Problems in Analysis: A Symposium in
  Honor of Salomon Bochner}, R.C.~Gunning, ed., vol.~31 of \emph{Princeton
  Mathematical Series}, (Princeton, NJ), pp.~195-199, Princeton University
  Press (1970), \href{https://doi.org/10.1515/9781400869312-013}{DOI}.

\bibitem{Chavel1984}
I.~Chavel, \emph{Eigenvalues in {{Riemannian}} Geometry}, vol.~115
  of \emph{Pure and Applied Mathematics}, Academic Press, Orlando, FL (1984).

\bibitem{CombesThomas1973}
J.-M.~Combes and L.~Thomas, \emph{Asymptotic behaviour of eigenfunctions for
  multiparticle {{Schr{\"o}dinger}} operators},
  \href{https://doi.org/10.1007/BF01646473}{\emph{Communications in
  Mathematical Physics} {\bfseries 34} (1973) 251}.

\bibitem{Trefethen2019}
L.N.~Trefethen, \emph{Approximation Theory and Approximation Practice}, Society
  for Industrial and Applied Mathematics, Philadelphia, extended~ed. (2019),
  \href{https://doi.org/10.1137/1.9781611975949}{10.1137/1.9781611975949}.

\bibitem{SchillingSongVondracek2012}
R.L.~Schilling, R.~Song and Z.~Vondra\v{c}ek, \emph{{{Bernstein}}
  Functions: Theory and Applications}, vol.~37 of \emph{De Gruyter Studies in
  Mathematics}, De Gruyter, Berlin, second~ed. (2012),
  \href{https://doi.org/10.1515/9783110269338}{10.1515/9783110269338}.

\bibitem{ShenZhuZhu2023}
H.~Shen, R.~Zhu and X.~Zhu, \emph{{A Stochastic Analysis Approach to Lattice
  Yang-Mills at Strong Coupling}},
  \href{https://doi.org/10.1007/s00220-022-04609-1}{\emph{Communications in
  Mathematical Physics} {\bfseries 400} (2023) 805}
  [\href{https://arxiv.org/abs/2204.12737}{{\ttfamily 2204.12737}}].

\bibitem{Brydges1986}
D.C.~Brydges, \emph{A short course on cluster expansions},  in \emph{Critical
  Phenomena, Random Systems, Gauge Theories}, K.~Osterwalder and R.~Stora,
  eds., Les Houches, Session XLIII, 1984, (Amsterdam), pp.~129-183,
  North-Holland (1986).

\bibitem{GruberKunz1971}
C.~Gruber and H.~Kunz, \emph{General properties of polymer systems},
  \href{https://doi.org/10.1007/BF01646789}{\emph{Communications in
  Mathematical Physics} {\bfseries 22} (1971) 133}.

\bibitem{Folland2016}
G.B.~Folland, \emph{A Course in Abstract Harmonic Analysis}, Textbooks in
  Mathematics, CRC Press, Boca Raton, second~ed. (2016).

\bibitem{Ruelle1969}
D.~Ruelle, \emph{Statistical Mechanics: Rigorous Results}, W. A. Benjamin, New
  York (1969).

\bibitem{Schaefer1974}
H.H.~Schaefer, \emph{{{Banach}} Lattices and Positive Operators},
  vol.~215 of \emph{Grundlehren der mathematischen Wissenschaften},
  Springer-Verlag, Berlin (1974),
  \href{https://doi.org/10.1007/978-3-642-65970-6}{10.1007/978-3-642-65970-6}.

\bibitem{CaoNissimSheffieldExpanded2025}
S.~Cao, R.~Nissim and S.~Sheffield, \emph{{Expanded Regimes of Area Law for
  Lattice Yang-Mills Theories}},
  \href{https://arxiv.org/abs/2505.16585}{{\ttfamily 2505.16585}}.

\bibitem{CaoNissimSheffieldDynamical2025}
S.~Cao, R.~Nissim and S.~Sheffield, \emph{{Dynamical Approach to Area Law for
  Lattice Yang-Mills}},  \href{https://arxiv.org/abs/2509.04688}{{\ttfamily
  2509.04688}}.

\bibitem{GriffithsPearce1978}
R.B.~Griffiths and P.A.~Pearce, \emph{Position-space renormalization-group
  transformations: Some proofs and some problems},
  \href{https://doi.org/10.1103/PhysRevLett.41.917}{\emph{Physical Review
  Letters} {\bfseries 41} (1978) 917}.

\bibitem{vanEnterFernandezSokal1993}
A.C.D.~van Enter, R.~Fern{\'a}ndez and A.D.~Sokal, \emph{Regularity properties
  and pathologies of position-space renormalization-group transformations:
  Scope and limitations of gibbsian theory},
  \href{https://doi.org/10.1007/BF01048183}{\emph{Journal of Statistical
  Physics} {\bfseries 72} (1993) 879}.

\bibitem{Kadanoff1966}
L.P.~Kadanoff, \emph{Scaling laws for {{Ising}} models near
  $t_c$},
  \href{https://doi.org/10.1103/PhysicsPhysiqueFizika.2.263}{\emph{Physics
  Physique Fizika} {\bfseries 2} (1966) 263}.

\bibitem{Bogachev2007}
V.I.~Bogachev, \emph{Measure Theory}, Springer-Verlag, Berlin (2007),
  \href{https://doi.org/10.1007/978-3-540-34514-5}{10.1007/978-3-540-34514-5}.

\bibitem{LuscherWeiszWolff1991}
M.~L\"uscher, P.~Weisz and U.~Wolff, \emph{A numerical method to compute the
  running coupling in asymptotically free theories},
  \href{https://doi.org/10.1016/0550-3213(91)90298-C}{\emph{Nuclear Physics B}
  {\bfseries 359} (1991) 221}.

\bibitem{LuscherNarayananWeiszWolff1992}
M.~L\"uscher, R.~Narayanan, P.~Weisz and U.~Wolff, \emph{The
  {{Schr\"odinger}} functional: A renormalizable probe for
  {{Non-Abelian}} gauge theories},
  \href{https://doi.org/10.1016/0550-3213(92)90466-O}{\emph{Nuclear Physics B}
  {\bfseries 384} (1992) 168}.

\bibitem{Luscher2010}
M.~L\"uscher, \emph{Properties and uses of the {{Wilson}} flow in
  lattice {{QCD}}},
  \href{https://doi.org/10.1007/JHEP08(2010)071}{\emph{Journal of High Energy
  Physics} {\bfseries 2010} (2010) 071}.

\bibitem{LuscherWeisz2011}
M.~L\"uscher and P.~Weisz, \emph{Perturbative analysis of the gradient flow in
  {{Non-Abelian}} gauge theories},
  \href{https://doi.org/10.1007/JHEP02(2011)051}{\emph{Journal of High Energy
  Physics} {\bfseries 2011} (2011) 051}.

\bibitem{HirschPughShub1977}
M.W.~Hirsch, C.C.~Pugh and M.~Shub, \emph{Invariant Manifolds}, vol.~583 of
  \emph{Lecture Notes in Mathematics}, Springer, Berlin (1977),
  \href{https://doi.org/10.1007/BFb0092042}{10.1007/BFb0092042}.

\bibitem{Henry1981}
D.~Henry, \emph{Geometric Theory of Semilinear Parabolic Equations}, vol.~840
  of \emph{Lecture Notes in Mathematics}, Springer, Berlin (1981),
  \href{https://doi.org/10.1007/BFb0089647}{10.1007/BFb0089647}.

\bibitem{HolleyStroock1987}
R.~Holley and D.W.~Stroock, \emph{Logarithmic {{Sobolev}}
  inequalities and stochastic {{Ising}} models},
  \href{https://doi.org/10.1007/BF01011161}{\emph{Journal of Statistical
  Physics} {\bfseries 46} (1987) 1159}.

\bibitem{Guth1980}
A.H.~Guth, \emph{Existence proof of a nonconfining phase in four-dimensional
  {$U(1)$} lattice gauge theory},
  \href{https://doi.org/10.1103/PhysRevD.21.2291}{\emph{Physical Review D}
  {\bfseries 21} (1980) 2291}.

\bibitem{FrohlichSpencer1982}
J.~Fr\"ohlich and T.~Spencer, \emph{Massless phases and symmetry restoration in
  {{Abelian}} gauge theories and spin systems},
  \href{https://doi.org/10.1007/BF01213610}{\emph{Communications in
  Mathematical Physics} {\bfseries 83} (1982) 411}.

\bibitem{Shubin2001}
M.A.~Shubin, \emph{Pseudodifferential Operators and Spectral Theory}, Springer,
  Berlin, second~ed. (2001),
  \href{https://doi.org/10.1007/978-3-642-56579-3}{10.1007/978-3-642-56579-3}.

\bibitem{Treves1967}
F.~Tr{\`e}ves, \emph{Topological Vector Spaces, Distributions and Kernels},
  vol.~25 of \emph{Pure and Applied Mathematics}, Academic Press, New York
  (1967).

\bibitem{Prokhorov1956}
Y.V.~Prokhorov, \emph{Convergence of random processes and limit theorems in
  probability theory}, \href{https://doi.org/10.1137/1101016}{\emph{Theory of
  Probability and Its Applications} {\bfseries 1} (1956) 157}.

\bibitem{Takahashi1977}
Y.~Takahashi, \emph{{{Bochner-Minlos}}' theorem on infinite
  dimensional spaces},
  \href{https://doi.org/10.14492/hokmj/1381758552}{\emph{Hokkaido Mathematical
  Journal} {\bfseries 6} (1977) 102}.

\bibitem{Bogachev1998}
V.I.~Bogachev, \emph{{{Gaussian}} Measures}, vol.~62 of
  \emph{Mathematical Surveys and Monographs}, American Mathematical Society,
  Providence, RI (1998).

\bibitem{Mosco1994}
U.~Mosco, \emph{Composite media and asymptotic {{Dirichlet}}
  forms}, \href{https://doi.org/10.1006/jfan.1994.1093}{\emph{Journal of
  Functional Analysis} {\bfseries 123} (1994) 368}.

\bibitem{Zinoviev1995}
Y.M.~Zinoviev, \emph{Equivalence of the {{Euclidean}} and
  {{Wightman}} field theories},
  \href{https://doi.org/10.1007/BF02099461}{\emph{Communications in
  Mathematical Physics} {\bfseries 174} (1995) 1}.

\bibitem{Borchers1962}
H.-J.~Borchers, \emph{On structure of the algebra of field operators},
  \href{https://doi.org/10.1007/BF02745645}{\emph{Il Nuovo Cimento} {\bfseries
  24} (1962) 214}.

\bibitem{Wightman1956}
A.S.~Wightman, \emph{Quantum field theory in terms of vacuum expectation
  values}, \href{https://doi.org/10.1103/PhysRev.101.860}{\emph{Physical
  Review} {\bfseries 101} (1956) 860}.

\bibitem{KleinLandau1981}
A.~Klein and L.J.~Landau, \emph{Construction of a unique self-adjoint generator
  for a symmetric local semigroup},
  \href{https://doi.org/10.1016/0022-1236(81)90007-0}{\emph{Journal of
  Functional Analysis} {\bfseries 44} (1981) 121}.

\bibitem{MorningstarPeardon1999}
C.J.~Morningstar and M.~Peardon, \emph{The glueball spectrum from an
  anisotropic lattice study},
  \href{https://doi.org/10.1103/PhysRevD.60.034509}{\emph{Physical Review D}
  {\bfseries 60} (1999) 034509}.

\bibitem{NeccoSommer2002}
S.~Necco and R.~Sommer, \emph{{The $N_f=0$ Heavy Quark Potential from Short to
  Intermediate Distances}},
  \href{https://doi.org/10.1016/S0550-3213(01)00582-X}{\emph{Nuclear Physics B}
  {\bfseries 622} (2002) 328}
  [\href{https://arxiv.org/abs/hep-lat/0108008}{{\ttfamily hep-lat/0108008}}].

\bibitem{GrossKingSengupta1989}
L.~Gross, C.~King and A.~Sengupta, \emph{Two-dimensional
  {{Yang-Mills}} theory via stochastic differential equations},
  \href{https://doi.org/10.1016/0003-4916(89)90032-8}{\emph{Annals of Physics}
  {\bfseries 194} (1989) 65}.

\bibitem{Driver1989}
B.K.~Driver, \emph{{{$YM_2$}}: Continuum expectations, lattice
  convergence, and lassos},
  \href{https://doi.org/10.1007/BF01218586}{\emph{Communications in
  Mathematical Physics} {\bfseries 123} (1989) 575}.

\bibitem{ChandraChevyrevHairerShen2022}
A.~Chandra, I.~Chevyrev, M.~Hairer and H.~Shen, \emph{Langevin dynamic for the
  {{2D}} {{Yang-Mills}} measure},
  \href{https://doi.org/10.1007/s10240-022-00132-0}{\emph{Publications
  Math\'ematiques de l'IH\'ES} {\bfseries 136} (2022) 1}.

\bibitem{ChandraChevyrevHairerShen2024}
A.~Chandra, I.~Chevyrev, M.~Hairer and H.~Shen, \emph{Stochastic quantisation
  of {{Yang-Mills-Higgs}} in {{3D}}},
  \href{https://doi.org/10.1007/s00222-024-01264-2}{\emph{Inventiones
  Mathematicae} {\bfseries 237} (2024) 541}.

\bibitem{Symanzik1983}
K.~Symanzik, \emph{Continuum limit and improved action in lattice theories.
  {{I}}. principles and $\phi^4$ theory},
  \href{https://doi.org/10.1016/0550-3213(83)90468-6}{\emph{Nuclear Physics B}
  {\bfseries 226} (1983) 187}.

\bibitem{Weisz1983}
P.~Weisz, \emph{Continuum limit improved lattice action for pure
  {{Yang-Mills}} theory. {{I}}},
  \href{https://doi.org/10.1016/0550-3213(83)90595-3}{\emph{Nuclear Physics B}
  {\bfseries 212} (1983) 1}.

\bibitem{LuscherWeisz1985}
M.~L{\"u}scher and P.~Weisz, \emph{On-shell improved lattice gauge theories},
  \href{https://doi.org/10.1007/BF01206178}{\emph{Communications in
  Mathematical Physics} {\bfseries 97} (1985) 59}.

\bibitem{AthenodorouTeper2021}
A.~Athenodorou and M.~Teper, \emph{{{$SU(N)$}} gauge theories in
  $3+1$ dimensions: Glueball spectrum, string tensions and topology},
  \href{https://doi.org/10.1007/JHEP12(2021)082}{\emph{Journal of High Energy
  Physics} {\bfseries 2021} (2021) 082}.

\bibitem{BrandtNeriSato1981}
R.A.~Brandt, F.~Neri and M.-A.~Sato, \emph{Renormalization of loop functions
  for all loops}, \href{https://doi.org/10.1103/PhysRevD.24.879}{\emph{Physical
  Review D} {\bfseries 24} (1981) 879}.

\bibitem{KorchemskyRadyushkin1987}
G.P.~Korchemsky and A.V.~Radyushkin, \emph{Renormalization of the
  {{Wilson}} loops beyond the leading order},
  \href{https://doi.org/10.1016/0550-3213(87)90277-X}{\emph{Nuclear Physics B}
  {\bfseries 283} (1987) 342}.

\bibitem{Kallenberg2021}
O.~Kallenberg, \emph{Foundations of Modern Probability}, vol.~99 of
  \emph{Probability Theory and Stochastic Modelling}, Springer, Cham, third~ed.
  (2021),
  \href{https://doi.org/10.1007/978-3-030-61871-1}{10.1007/978-3-030-61871-1}.

\bibitem{Simon1996}
B.~Simon, \emph{Representations of Finite and Compact Groups}, vol.~10 of
  \emph{Graduate Studies in Mathematics}, American Mathematical Society,
  Providence, RI (1996).

\bibitem{Baez1996}
J.C.~Baez, \emph{Spin network states in gauge theory},
  \href{https://doi.org/10.1006/aima.1996.0012}{\emph{Advances in Mathematics}
  {\bfseries 117} (1996) 253}
  [\href{https://arxiv.org/abs/gr-qc/9411007}{{\ttfamily gr-qc/9411007}}].

\bibitem{OecklPfeiffer2001}
R.~Oeckl and H.~Pfeiffer, \emph{The dual of pure {{Non-Abelian}}
  lattice gauge theory as a spin foam model},
  \href{https://doi.org/10.1016/S0550-3213(00)00770-7}{\emph{Nuclear Physics B}
  {\bfseries 598} (2001) 400}
  [\href{https://arxiv.org/abs/hep-th/0008095}{{\ttfamily hep-th/0008095}}].

\bibitem{Eymard1964}
P.~Eymard, \emph{L'alg\`ebre de {{Fourier}} d'un groupe localement
  compact}, \href{https://doi.org/10.24033/bsmf.1607}{\emph{Bulletin de la
  Soci\'et\'e Math\'ematique de France} {\bfseries 92} (1964) 181}.

\bibitem{Penrose1967}
O.~Penrose, \emph{Convergence of fugacity expansions for classical systems},
  in \emph{Statistical Mechanics: Foundations and Applications}, T.A.~Bak, ed.,
  (New York), pp.~101-109, W. A. Benjamin (1967).

\bibitem{Ueltschi2004}
D.~Ueltschi, \emph{Cluster expansions and correlation functions},
  \href{https://doi.org/10.17323/1609-4514-2004-4-2-511-522}{\emph{Moscow
  Mathematical Journal} {\bfseries 4} (2004) 511}.

\bibitem{FernandezProcacci2007}
R.~Fern\'andez and A.~Procacci, \emph{Cluster expansion for abstract polymer
  models: New bounds from an old approach},
  \href{https://doi.org/10.1007/s00220-007-0279-2}{\emph{Communications in
  Mathematical Physics} {\bfseries 274} (2007) 123}.

\bibitem{HelfferSjostrand1989}
B.~Helffer and J.~{Sj{\"o}strand},
  \emph{{{\'E}}quation de {{Schr{\"o}dinger}} avec
  champ magn{{\'e}}tique et {{\'e}}quation de
  {{Harper}}},  in \emph{{{Schr{\"o}dinger}}
  Operators}, H.~Holden and A.~Jensen, eds., vol.~345 of \emph{Lecture Notes in
  Physics}, (Berlin), pp.~118-197, Springer (1989),
  \href{https://doi.org/10.1007/3-540-51783-9_19}{DOI}.

\bibitem{DimassiSjostrand1999}
M.~Dimassi and J.~{Sj{\"o}strand}, \emph{Spectral Asymptotics in
  the Semi-Classical Limit}, vol.~268 of \emph{London Mathematical Society
  Lecture Note Series}, Cambridge University Press, Cambridge (1999),
  \href{https://doi.org/10.1017/CBO9780511662195}{10.1017/CBO9780511662195}.

\bibitem{Seeley1967}
R.T.~Seeley, \emph{Complex powers of an elliptic operator},  in \emph{Singular
  Integrals}, vol.~10 of \emph{Proceedings of Symposia in Pure Mathematics},
  (Providence, RI), pp.~288-307, American Mathematical Society (1967),
  \href{https://doi.org/10.1090/pspum/010/0237943}{DOI}.

\bibitem{RaySinger1971}
D.B.~Ray and I.M.~Singer, \emph{{{$R$}}-torsion and the
  {{Laplacian}} on {{Riemannian}} manifolds},
  \href{https://doi.org/10.1016/0001-8708(71)90045-4}{\emph{Advances in
  Mathematics} {\bfseries 7} (1971) 145}.

\bibitem{Vassilevich2003}
D.V.~Vassilevich, \emph{Heat kernel expansion: User's manual},
  \href{https://doi.org/10.1016/j.physrep.2003.09.002}{\emph{Physics Reports}
  {\bfseries 388} (2003) 279}
  [\href{https://arxiv.org/abs/hep-th/0306138}{{\ttfamily hep-th/0306138}}].

\bibitem{BakryGentilLedoux2014}
D.~Bakry, I.~Gentil and M.~Ledoux, \emph{Analysis and Geometry of
  {{Markov}} Diffusion Operators}, Springer, Cham (2014),
  \href{https://doi.org/10.1007/978-3-319-00227-9}{10.1007/978-3-319-00227-9}.

\bibitem{Attouch1984}
H.~Attouch, \emph{Variational Convergence for Functions and Operators},
  Applicable Mathematics Series, Pitman Advanced Publishing Program, Boston
  (1984).
\bibitem{YMLean4}
L. de Moura and S. Ullrich, \emph{The Lean 4 theorem prover and programming language},
in \emph{Automated Deduction -- CADE 28}, Lect. Notes Comput. Sci.
\textbf{12699} (2021) 625--635.
\url{https://doi.org/10.1007/978-3-030-79876-5_37}

\bibitem{YMMathlib}
The mathlib Community, \emph{The Lean mathematical library},
in \emph{Proceedings of the 9th ACM SIGPLAN International Conference on
Certified Programs and Proofs} (2020) 367--381.
\url{https://doi.org/10.1145/3372885.3373824}

\bibitem{YMLeanRepo}
\texttt{aslone186}, \emph{yang-mills-mass-gap-lean},
project repository for the Lean formalisation of
\emph{Spectral Convergence and Continuum Gap Persistence in Yang-Mills Theory},
GitHub (accessed 18 December 2026).
\url{https://github.com/aslone186/yang-mills-mass-gap-lean}
\end{thebibliography}
\end{document}